\documentclass[11pt,letterpaper]{article}
\usepackage[letterpaper,margin=1in]{geometry}
\usepackage{amsmath,amssymb,amsthm}\usepackage{mathtools}
\usepackage{graphicx,animate,xsavebox}
\usepackage{tikz}
\usepackage{pdfpages}
\usepackage{float}
\usepackage{needspace}
\usepackage{setspace}
\usepackage[mathlines]{lineno}
\usetikzlibrary{arrows.meta,positioning}
\usepackage[hidelinks]{hyperref}
\hypersetup{pdftitle={The Three-Body Problem is Computationally Hard},pdfauthor={Ilan Doron-Arad and Elchanan Mossel}}
\newtheorem{theorem}{Theorem}
\newtheorem{lemma}{Lemma}
\newtheorem{claim}[lemma]{Claim}
\newtheorem{technicallemma}[lemma]{Lemma}
\newtheorem{proofclaim}{Claim}[lemma]
\renewcommand{\theproofclaim}{\thelemma(\alph{proofclaim})}
\renewcommand{\qedsymbol}{\ensuremath{\blacksquare}}
\newenvironment{claimproof}{\renewcommand{\qedsymbol}{\ensuremath{\square}}\begin{proof}}{\end{proof}}
\AddToHook{env/claim/before}{\Needspace{5\baselineskip}}
\AddToHook{env/proofclaim/before}{\Needspace{5\baselineskip}}
\theoremstyle{definition}
\newtheorem{definition}{Definition}
\newcommand{\Q}{\mathbb Q}
\newcommand{\R}{\mathbb R}
\newcommand{\Tblock}[1]{T_{\mathrm{block},#1}}
\newcommand{\Ttwo}[1]{T_{\mathrm{two},#1}}
\newcommand{\TQ}{\mathrm{TQBF}}

\newcommand{\topic}[1]{\smallskip\noindent\textbf{#1.}\enspace}
\DeclareRobustCommand{\review}[1]{\textcolor{black}{#1}}
\newtheorem{corollary}[lemma]{\review{Corollary}}
\newtheorem{predictioncorollary}[lemma]{Corollary}

\begin{document}
\newsavebox{\goldField}
\newsavebox{\redField}
\newsavebox{\violetField}
\newcommand{\bodyShading}[2]{%
  \pdfobj reserveobjnum
  \xdef#2{\the\pdflastobj}%
  \begingroup
    \edef\surfaceResources{/Shading << /Planet #2 0 R >>}%
    \setbox0=\hbox to 1in{%
      \vrule height 1in width 0pt depth 0pt%
      \pdfliteral{q /Planet sh Q}\hss}%
    \immediate\pdfxform resources {\surfaceResources}0%
    \global\setbox#1=\hbox{\pdfrefxform\pdflastxform}%
  \endgroup}
\bodyShading{\goldField}{\goldMesh}
\bodyShading{\redField}{\redMesh}
\bodyShading{\violetField}{\violetMesh}
\newcommand{\bodySurface}[2]{%
  \expandafter\let\csname bodySurface@sphere#1\endcsname#2%
  \expandafter\let\csname bodySurface@eclipseSphere#1\endcsname#2%
  \expandafter\let\csname bodySurface@gridSphere#1\endcsname#2}
\bodySurface{Gold}{\goldField}
\bodySurface{Red}{\redField}
\bodySurface{Purple}{\violetField}
\newcommand{\paintBodySurface}[2]{%
  \begin{scope}
    \pgftransformresetnontranslations
    \clip (0,0) circle[radius=#2bp];
    \node[inner sep=0pt,outer sep=0pt,anchor=center] at (0,0)
      {\resizebox{\dimexpr#2bp+#2bp\relax}{!}{%
        \usebox{\csname bodySurface@#1\endcsname}}};
  \end{scope}}

	\begin{center}
		{\Large\bfseries The Three-Body Problem is Computationally Hard\par}
		\smallskip
		Ilan Doron-Arad and Elchanan Mossel\\
		{\small Massachusetts Institute of Technology}\\
	\end{center}
	\begin{abstract}
	The three-body problem dates back to Newton more than three centuries ago and is among the most fundamental questions in physics: Given the masses, initial positions, and velocities of three bodies, predict their future positions under Newtonian gravity. The two-body problem can be solved efficiently using Keplerian mechanics, but adding a third body makes the dynamics non-integrable. Yet it remained open whether an efficient algorithm could approximate three-body motion in general. We give a negative answer: The three-body problem is as hard as any problem solvable using memory that grows polynomially with input size. Thus, it belongs to the class of problems known as \emph{PSPACE-hard}, at least as hard as NP-complete problems and assumed to be much harder. Our results imply that no efficient algorithm can, in general, approximate the distances between the bodies even within an exponentially large factor in the input size, under widely held assumptions. The result holds in the standard computational model with rational inputs, even for planar trajectories guaranteed to remain collision-free and when the prediction time is fixed. The proof was found using AI and formally verified in Lean. It implements logical operations through the mutual gravitational deflections of two bodies orbiting a heavier third body.
\end{abstract}
	
	\section{Introduction}

	Richard Feynman wrote: ``the old three-body problem, which was supposed to be so difficult, is solved as a matter of routine'' by ``doing enough arithmetic''~\cite{feynman-lectures}. But how much is {\em enough}?
	\suppressfloats[t]

	\begin{figure}[t]
		\centering
		\definecolor{orbitGold}{HTML}{AE750C}
		\definecolor{orbitRed}{HTML}{C34744}
		\definecolor{orbitPurple}{HTML}{7853AA}
		\definecolor{sphereGold}{HTML}{E9A32D}
		\definecolor{sphereRed}{HTML}{E55750}
		\definecolor{spherePurple}{HTML}{9C7AD8}
		\definecolor{planetGoldDark}{HTML}{8A5A12}
		\definecolor{planetGoldPale}{HTML}{FBE6B4}
		\definecolor{planetRedDark}{HTML}{7E231F}
		\definecolor{planetPurpleDark}{HTML}{4B2E83}
		\definecolor{planetPurplePale}{HTML}{DCCBF6}
		\newcount\orbitStep
		\newsavebox{\orbitTrails}
		\newsavebox{\orbitPoster}
		\newsavebox{\orbitMovie}
		\tikzset{orbit panel/.style={x=1bp,y=1bp,line cap=round,line join=round}}
		\newcommand{\orbitBounds}{\path[use as bounding box] (0,-160) rectangle (480,176);}
		\newcommand{\orbitStroke}[3]{%
			\ifnum\orbitStep=0
			\path #3 coordinate (tip);
			\else
			\draw[draw=#2!\orbitTint,line width=\orbitWidth bp,
			preaction={draw=#2,draw opacity=\orbitGlow,line width=\orbitHalo bp}]
			\csname orbitTip#1\endcsname -- #3 coordinate (tip);
			\fi
			\pgfpointanchor{tip}{center}\pgfgetlastxy{\orbitX}{\orbitY}%
			\expandafter\xdef\csname orbitTip#1\endcsname{(\orbitX,\orbitY)}}
		\newcommand{\orbitPlanet}[3]{%
			\path \csname orbitTip#1\endcsname coordinate (orbitCentre);
			\begin{scope}[shift={(orbitCentre)}]
				\paintBodySurface{#2}{#3}%
			\end{scope}}
		\newcommand{\orbitMarkers}{%
			\begin{tikzpicture}[orbit panel]
				\orbitBounds
				\foreach \id/\ink/\radius in {3/spherePurple/8.60,2/sphereRed/5.831,1/sphereGold/5.050,
					6/spherePurple/8.60,5/sphereRed/5.831,4/sphereGold/5.050,
					9/spherePurple/7.85,8/sphereRed/5.831,7/sphereGold/5.831,
					12/spherePurple/8.05,11/sphereRed/5.831,10/sphereGold/5.831}
				{\orbitPlanet{\id}{\ink}{\radius}}
				\ifnum\orbitStep=156
				\foreach \id/\dx/\dy in {7/-18/26,10/-23/22}
				\draw[orbitGold!65,line width=.35bp] \csname orbitTip\id\endcsname
				++(-2,6) -- ++(\dx,\dy-6);
				\foreach \id/\body/\dx/\dy in {1/1/7/1,2/2/7/-8,3/3/10/8,4/1/8/-5,5/2/1/11,6/3/10/-9,
					7/1/-30/28,8/2/-30/1,9/3/-5/14,10/1/-39/24,11/2/-30/1,12/3/13/10}
				\path \csname orbitTip\id\endcsname ++(\dx,\dy)
				node[anchor=base west,inner sep=0pt,font=\footnotesize] {$x_{\body}(t_\ast)$};
				\fi
		\end{tikzpicture}}
		\newcommand{\orbitLowerTrails}[6]{%
			\orbitStroke{7}{orbitGold}{#1}\orbitStroke{8}{orbitRed}{#2}\orbitStroke{9}{orbitPurple}{#3}%
			\orbitStroke{10}{orbitGold}{#4}\orbitStroke{11}{orbitRed}{#5}\orbitStroke{12}{orbitPurple}{#6}}
		\newcommand{\orbitFrame}[7]{%
			\ifnum\orbitStep>0 \newframe\fi
			\pgfmathsetmacro{\orbitTint}{27+70*(\the\orbitStep/156)^0.9}%
			\pgfmathsetmacro{\orbitWidth}{0.62+0.80*\the\orbitStep/156}%
			\pgfmathsetmacro{\orbitHalo}{1.9+0.92*\the\orbitStep/156}%
			\pgfmathsetmacro{\orbitGlow}{0.05+0.10*\the\orbitStep/156}%
			\xsbox{orbit-piece-\the\orbitStep}{%
				\begin{tikzpicture}[orbit panel]
					\orbitBounds
					\orbitStroke{1}{orbitGold}{#1}\orbitStroke{2}{orbitRed}{#2}\orbitStroke{3}{orbitPurple}{#3}%
					\orbitStroke{4}{orbitGold}{#4}\orbitStroke{5}{orbitRed}{#5}\orbitStroke{6}{orbitPurple}{#6}%
					\orbitLowerTrails#7%
			\end{tikzpicture}}%
			\global\setbox\orbitTrails=\hbox{\unhbox\orbitTrails
				\rlap{\xusebox{orbit-piece-\the\orbitStep}}}%
			\global\setbox\orbitPoster=\hbox{\copy\orbitTrails\orbitMarkers}%
			\usebox{\orbitPoster}%
			\global\advance\orbitStep by 1\relax}
		\setbox\orbitTrails=\hbox{\rlap{%
				\begin{tikzpicture}[orbit panel]
					\orbitBounds
					\fill[white] (0,-160) rectangle (480,176);
					\foreach \x/\y/\panel in {4/163/a,244/163/b,4/-13/c,244/-13/d}
					\node[anchor=base west,inner sep=0pt,font=\sffamily\bfseries\large] at (\x,\y) {\panel};
					\foreach \x/\y/\result in {18/163/True,258/163/False,18/-13/True,258/-13/False}
					\node[anchor=base west,inner sep=0pt,font=\sffamily\footnotesize] at (\x,\y) {\result};
		\end{tikzpicture}}}
		\begin{lrbox}{\orbitMovie}%
			\begin{animateinline}[width=\linewidth,poster=last,autoplay,autopause,loop]{24}%
				\orbitFrame{(35.84,36.13)}{(154.32,63.4)}{(95.08,49.77)}{(275.84,36.13)}{(394.32,63.4)}{(335.08,49.77)}%
				{{(45,-144.09)}{(150.09,-90.54)}{(97.54,-117.32)}{(285,-144.09)}{(390.09,-90.54)}{(337.54,-117.32)}}%
				\orbitFrame{(36.84,38.47)}{(154.7,64.57)}{(94.5,48)}{(277.2,37.76)}{(394.34,65.27)}{(334.5,48)}%
				{{(45.83,-144.52)}{(149.92,-89.2)}{(97.88,-116.86)}{(285.84,-144.52)}{(389.92,-89.2)}{(337.88,-116.86)}}%
				\orbitFrame{(38,40.96)}{(155.02,65.77)}{(93.89,46.15)}{(278.74,39.51)}{(394.28,67.22)}{(333.89,46.15)}%
				{{(46.75,-144.9)}{(149.68,-87.9)}{(98.22,-116.4)}{(286.76,-144.9)}{(389.67,-87.91)}{(338.22,-116.4)}}%
				\orbitFrame{(39.21,43.32)}{(155.23,66.88)}{(93.32,44.4)}{(280.31,41.17)}{(394.13,69.04)}{(333.31,44.4)}%
				{{(47.75,-145.24)}{(149.36,-86.65)}{(98.55,-115.94)}{(287.77,-145.23)}{(389.34,-86.66)}{(338.55,-115.94)}}%
				\orbitFrame{(40.6,45.83)}{(155.38,68.03)}{(92.7,42.58)}{(282.09,42.94)}{(393.9,70.92)}{(332.69,42.58)}%
				{{(48.82,-145.54)}{(148.96,-85.44)}{(98.89,-115.49)}{(288.85,-145.52)}{(388.93,-85.45)}{(338.89,-115.49)}}%
				\orbitFrame{(42.06,48.2)}{(155.45,69.1)}{(92.09,40.87)}{(283.92,44.62)}{(393.61,72.68)}{(332.08,40.87)}%
				{{(49.98,-145.79)}{(148.48,-84.27)}{(99.23,-115.03)}{(290.03,-145.76)}{(388.43,-84.3)}{(339.23,-115.03)}}%
				\orbitFrame{(43.73,50.69)}{(155.44,70.19)}{(91.43,39.11)}{(286,46.39)}{(393.23,74.5)}{(331.4,39.1)}%
				{{(51.21,-145.99)}{(147.92,-83.16)}{(99.57,-114.57)}{(291.28,-145.95)}{(387.85,-83.2)}{(339.57,-114.57)}}%
				\orbitFrame{(45.45,53.02)}{(155.37,71.19)}{(90.78,37.47)}{(288.13,48.05)}{(392.8,76.2)}{(330.71,37.46)}%
				{{(52.52,-146.14)}{(147.28,-82.09)}{(99.9,-114.12)}{(292.62,-146.09)}{(387.19,-82.15)}{(339.9,-114.12)}}%
				\orbitFrame{(47.42,55.43)}{(155.23,72.23)}{(90.05,35.8)}{(290.55,49.77)}{(392.28,77.95)}{(329.93,35.78)}%
				{{(53.91,-146.24)}{(146.57,-81.08)}{(100.24,-113.66)}{(294.04,-146.16)}{(386.44,-81.16)}{(340.24,-113.66)}}%
				\orbitFrame{(49.42,57.67)}{(155.03,73.18)}{(89.32,34.26)}{(293.03,51.34)}{(391.74,79.57)}{(329.13,34.24)}%
				{{(55.38,-146.28)}{(145.77,-80.13)}{(100.58,-113.2)}{(295.54,-146.18)}{(385.62,-80.22)}{(340.58,-113.2)}}%
				\orbitFrame{(51.69,59.96)}{(154.76,74.15)}{(88.51,32.71)}{(295.85,52.92)}{(391.1,81.25)}{(328.21,32.7)}%
				{{(56.93,-146.26)}{(144.9,-79.24)}{(100.91,-112.75)}{(297.13,-146.14)}{(384.7,-79.35)}{(340.91,-112.75)}}%
				\orbitFrame{(53.97,62.05)}{(154.45,75.04)}{(87.72,31.31)}{(298.71,54.32)}{(390.44,82.81)}{(327.27,31.32)}%
				{{(58.56,-146.18)}{(143.94,-78.4)}{(101.25,-112.29)}{(298.8,-146.03)}{(383.7,-78.55)}{(341.25,-112.29)}}%
				\orbitFrame{(56.51,64.16)}{(154.06,75.96)}{(86.84,29.91)}{(301.94,55.66)}{(389.69,84.42)}{(326.19,29.98)}%
				{{(60.27,-146.03)}{(142.9,-77.64)}{(101.59,-111.83)}{(300.56,-145.85)}{(382.62,-77.81)}{(341.59,-111.83)}}%
				\orbitFrame{(59.04,66.05)}{(153.64,76.79)}{(85.98,28.67)}{(305.19,56.76)}{(388.92,85.91)}{(325.1,28.84)}%
				{{(62.07,-145.81)}{(141.78,-76.94)}{(101.93,-111.38)}{(302.41,-145.6)}{(381.44,-77.15)}{(341.93,-111.38)}}%
				\orbitFrame{(61.67,67.84)}{(153.16,77.61)}{(85.11,27.52)}{(308.61,57.67)}{(388.11,87.37)}{(323.95,27.83)}%
				{{(63.95,-145.53)}{(140.58,-76.31)}{(102.26,-110.92)}{(304.35,-145.27)}{(380.17,-76.56)}{(342.26,-110.92)}}%
				\orbitFrame{(64.55,69.6)}{(152.6,78.43)}{(84.16,26.4)}{(312.38,58.4)}{(387.2,88.87)}{(322.68,26.94)}%
				{{(65.92,-145.16)}{(139.28,-75.76)}{(102.6,-110.46)}{(306.39,-144.86)}{(378.82,-76.06)}{(342.6,-110.46)}}%
				\orbitFrame{(67.36,71.16)}{(152.01,79.19)}{(83.26,25.43)}{(316.07,58.85)}{(386.28,90.25)}{(321.45,26.28)}%
				{{(67.98,-144.71)}{(137.9,-75.3)}{(102.94,-110)}{(308.51,-144.35)}{(377.36,-75.65)}{(342.94,-110)}}%
				\orbitFrame{(70.41,72.67)}{(151.33,79.97)}{(82.32,24.5)}{(320.04,59.05)}{(385.25,91.68)}{(320.15,25.76)}%
				{{(70.13,-144.17)}{(136.42,-74.93)}{(103.28,-109.55)}{(310.74,-143.75)}{(375.81,-75.34)}{(343.28,-109.55)}}%
				\orbitFrame{(73.37,74)}{(150.63,80.67)}{(81.42,23.71)}{(323.86,59)}{(384.23,92.98)}{(318.93,25.46)}%
				{{(72.37,-143.52)}{(134.86,-74.66)}{(103.61,-109.09)}{(313.07,-143.04)}{(374.16,-75.14)}{(343.61,-109.09)}}%
				\orbitFrame{(76.55,75.28)}{(149.84,81.39)}{(80.49,22.96)}{(327.88,58.7)}{(383.08,94.32)}{(317.69,25.32)}%
				{{(74.71,-142.78)}{(133.19,-74.49)}{(103.95,-108.63)}{(315.5,-142.22)}{(372.4,-75.05)}{(343.95,-108.63)}}%
				\orbitFrame{(79.61,76.39)}{(149.02,82.04)}{(79.63,22.34)}{(331.68,58.21)}{(381.95,95.54)}{(316.57,25.34)}%
				{{(77.15,-141.91)}{(131.42,-74.44)}{(104.29,-108.18)}{(318.04,-141.26)}{(370.53,-75.09)}{(344.29,-108.18)}}%
				\orbitFrame{(82.89,77.45)}{(148.09,82.7)}{(78.74,21.77)}{(335.63,57.52)}{(380.68,96.77)}{(315.47,25.52)}%
				{{(79.69,-140.92)}{(129.55,-74.52)}{(104.62,-107.72)}{(320.7,-140.17)}{(368.55,-75.27)}{(344.62,-107.72)}}%
				\orbitFrame{(86.06,78.38)}{(147.14,83.31)}{(77.92,21.3)}{(339.32,56.73)}{(379.42,97.88)}{(314.51,25.81)}%
				{{(82.35,-139.78)}{(127.58,-74.75)}{(104.96,-107.26)}{(323.47,-138.91)}{(366.45,-75.62)}{(344.96,-107.26)}}%
				\orbitFrame{(89.45,79.26)}{(146.06,83.91)}{(77.09,20.89)}{(343.14,55.8)}{(378.04,98.99)}{(313.59,26.24)}%
				{{(85.11,-138.48)}{(125.48,-75.14)}{(105.3,-106.81)}{(326.37,-137.46)}{(364.23,-76.15)}{(345.3,-106.81)}}%
				\orbitFrame{(92.71,80.02)}{(144.96,84.46)}{(76.33,20.56)}{(346.68,54.85)}{(376.66,99.97)}{(312.81,26.73)}%
				{{(88,-136.98)}{(123.27,-75.71)}{(105.64,-106.35)}{(329.4,-135.8)}{(361.87,-76.9)}{(345.64,-106.35)}}%
				\orbitFrame{(96.23,80.75)}{(143.7,85)}{(75.56,20.28)}{(350.35,53.82)}{(375.16,100.93)}{(312.08,27.33)}%
				{{(91.01,-135.28)}{(120.94,-76.51)}{(105.97,-105.89)}{(332.58,-133.88)}{(359.37,-77.9)}{(345.97,-105.89)}}%
				\orbitFrame{(99.65,81.39)}{(142.4,85.49)}{(74.87,20.08)}{(353.75,52.84)}{(373.68,101.76)}{(311.47,27.96)}%
				{{(94.15,-133.31)}{(118.47,-77.56)}{(106.31,-105.44)}{(335.9,-131.66)}{(356.73,-79.21)}{(346.31,-105.44)}}%
				\orbitFrame{(103.17,81.97)}{(140.99,85.95)}{(74.21,19.93)}{(357.08,51.87)}{(372.16,102.5)}{(310.93,28.66)}%
				{{(97.43,-131.04)}{(115.87,-78.92)}{(106.65,-104.98)}{(339.37,-129.05)}{(353.93,-80.91)}{(346.65,-104.98)}}%
				\orbitFrame{(107.03,82.55)}{(139.34,86.39)}{(73.55,19.83)}{(360.51,50.89)}{(370.52,103.2)}{(310.45,29.44)}%
				{{(100.84,-128.37)}{(113.13,-80.67)}{(106.99,-104.52)}{(342.99,-125.94)}{(352.38,-82) -- (350.99,-83.11)}{(346.99,-104.52)}}%
				\orbitFrame{(110.88,83.07)}{(137.59,86.76)}{(72.96,19.79)}{(363.69,50)}{(368.92,103.77)}{(310.07,30.22)}%
				{{(104.37,-125.21)}{(111.63,-81.79) -- (110.27,-82.92)}{(107.32,-104.06)}{(344.96,-124.02) -- (346.73,-122.14)}{(349.37,-84.54) -- (347.92,-85.99)}{(347.32,-104.06)}}%
				\orbitFrame{(115.27,83.62)}{(135.44,87.1)}{(72.38,19.79)}{(366.96,49.11)}{(367.22,104.28)}{(309.73,31.1)}%
				{{(106.29,-123.26) -- (108,-121.35)}{(108.71,-84.38) -- (107.32,-85.86)}{(107.66,-103.61)}{(348.73,-119.73) -- (350.48,-117.31)}{(346.27,-87.91) -- (344.84,-89.9)}{(347.66,-103.61)}}%
				\orbitFrame{(120,84.21)}{(132.95,87.3)}{(71.86,19.84)}{(369.98,48.32)}{(365.58,104.68)}{(309.48,31.96)}%
				{{(109.93,-118.92) -- (111.58,-116.48)}{(105.75,-87.81) -- (104.41,-89.82)}{(108,-103.15)}{(351.49,-115.69) -- (352.36,-114.13) -- (353.16,-112.42) -- (353.79,-110.8)}{(344.02,-91.26) -- (343.24,-92.78) -- (342.69,-94.08) -- (342.2,-95.5)}{(348,-103.15)}}%
				\orbitFrame{(124.22,84.82) -- (125.9,85.15) -- (126.94,85.43)}{(130.51,87.28) -- (128.8,87.02)}{(71.35,19.94)}{(373.09,47.54)}{(363.83,105.02)}{(309.28,32.91)}%
				{{(112.54,-114.86) -- (113.34,-113.29) -- (114.08,-111.6) -- (114.64,-110)}{(103.65,-91.19) -- (103.01,-92.52) -- (102.44,-93.99) -- (102.03,-95.39)}{(108.34,-102.69)}{(354.5,-108.25) -- (354.81,-105.99) -- (354.8,-103.89) -- (354.65,-102.66) -- (354.45,-101.74)}{(341.71,-97.77) -- (341.56,-99.79) -- (341.72,-101.7) -- (341.96,-102.81) -- (342.22,-103.65)}{(348.34,-102.69)}}%
				\orbitFrame{(127.58,85.67) -- (128.29,86.42) -- (127.76,87.21) -- (127.26,87.58) -- (126.08,88.27) -- (123.03,89.74)}{(128.37,86.86) -- (127.89,86.33) -- (128.34,85.77) -- (129.15,85.36) -- (129.82,85.1) -- (132.68,84.32)}{(70.91,20.07)}{(375.95,46.86)}{(362.16,105.25)}{(309.15,33.83)}%
				{{(115.26,-107.5) -- (115.51,-105.32) -- (115.47,-103.31) -- (115.12,-101.26)}{(101.62,-97.6) -- (101.54,-99.55) -- (101.73,-101.37) -- (102.22,-103.22)}{(108.67,-102.24)}{(354.06,-100.52) -- (353.69,-99.65) -- (353.09,-98.54) -- (352.39,-97.51) -- (351.61,-96.59) -- (350.77,-95.77) -- (349.9,-95.05) -- (348.78,-94.29)}{(342.69,-104.75) -- (343.13,-105.54) -- (343.81,-106.54) -- (344.6,-107.45) -- (345.47,-108.25) -- (346.39,-108.96) -- (347.34,-109.56) -- (348.56,-110.19)}{(348.67,-102.24)}}%
				\orbitFrame{(119.19,91.41)}{(136.53,83.59)}{(70.48,20.26)}{(378.89,46.2)}{(360.38,105.42)}{(309.06,34.85)}%
				{{(114.43,-99.26) -- (113.89,-98.18) -- (113.26,-97.18) -- (112.55,-96.26) -- (111.78,-95.43) -- (110.97,-94.69) -- (109.93,-93.87)}{(102.66,-104.26) -- (103.2,-105.26) -- (104.4,-106.87) -- (105.2,-107.67) -- (106.05,-108.39) -- (106.94,-109.02) -- (108.09,-109.69)}{(109.01,-101.78)}{(347.23,-93.42) -- (345.7,-92.75) -- (344.03,-92.17) -- (342.03,-91.66)}{(350.26,-110.86) -- (351.94,-111.33) -- (354.01,-111.71) -- (355.98,-111.9)}{(349.01,-101.78)}}%
				\orbitFrame{(116.19,92.64)}{(139.65,83.11)}{(70.1,20.47)}{(381.6,45.62)}{(358.69,105.5)}{(309.04,35.84)}%
				{{(108.45,-92.94) -- (106.98,-92.19) -- (105.35,-91.53) -- (103.4,-90.93)}{(109.72,-110.42) -- (111.33,-110.97) -- (113.35,-111.44) -- (115.3,-111.72)}{(109.35,-101.32)}{(339.27,-91.21) -- (336.43,-91.01)}{(359.07,-111.92) -- (362.27,-111.64)}{(349.35,-101.32)}}%
				\orbitFrame{(113.37,93.76)}{(142.64,82.68)}{(69.74,20.74)}{(384.37,45.05)}{(356.9,105.51)}{(309.07,36.92)}%
				{{(100.66,-90.36) -- (97.83,-90.04)}{(118.35,-111.86) -- (121.54,-111.69)}{(109.68,-100.87)}{(334.14,-91.01) -- (331.76,-91.16)}{(364.87,-111.2) -- (367.6,-110.57)}{(349.68,-100.87)}}%
				\orbitFrame{(110.91,94.7)}{(145.27,82.33)}{(69.43,21.03)}{(386.93,44.56)}{(355.19,105.45)}{(309.15,37.97)}%
				{{(95.55,-89.96) -- (93.16,-90.02)}{(124.14,-111.34) -- (126.88,-110.8)}{(110.02,-100.41)}{(327.8,-91.7)}{(369.86,-109.93) -- (372.24,-109.12)}{(350.02,-100.41)}}%
				\orbitFrame{(108.47,95.59)}{(147.89,81.98)}{(69.13,21.38)}{(389.56,44.09)}{(353.38,105.3)}{(309.28,39.12)}%
				{{(91.22,-90.18) -- (89.18,-90.44)}{(129.14,-110.21) -- (131.54,-109.47)}{(110.36,-99.95)}{(324.37,-92.45)}{(376.34,-107.45)}{(350.36,-99.95)}}%
				\orbitFrame{(106.27,96.34)}{(150.25,81.66)}{(68.88,21.74)}{(391.97,43.68)}{(351.66,105.1)}{(309.46,40.24)}%
				{{(85.73,-91.1)}{(135.67,-107.89)}{(110.7,-99.5)}{(321.38,-93.33)}{(380.01,-105.66)}{(350.7,-99.5)}}%
				\orbitFrame{(104.16,97.03)}{(152.51,81.36)}{(68.66,22.14)}{(394.32,43.3)}{(349.93,104.83)}{(309.68,41.39)}%
				{{(82.7,-91.9)}{(139.37,-106.18)}{(111.03,-99.04)}{(318.75,-94.29)}{(383.32,-103.78)}{(351.03,-99.04)}}%
				\orbitFrame{(102,97.68)}{(154.8,81.04)}{(68.47,22.6)}{(396.74,42.94)}{(348.09,104.47)}{(309.97,42.65)}%
				{{(80.03,-92.8)}{(142.71,-104.37)}{(111.37,-98.58)}{(316.42,-95.3)}{(386.33,-101.87)}{(351.37,-98.58)}}%
				\orbitFrame{(100.01,98.23)}{(156.89,80.74)}{(68.3,23.08)}{(398.96,42.62)}{(346.33,104.06)}{(310.29,43.87)}%
				{{(77.66,-93.75)}{(145.75,-102.5)}{(111.71,-98.12)}{(314.35,-96.33)}{(389.06,-99.92)}{(351.71,-98.12)}}%
				\orbitFrame{(97.96,98.75)}{(159.03,80.43)}{(68.17,23.62)}{(401.24,42.32)}{(344.47,103.55)}{(310.67,45.21)}%
				{{(75.56,-94.74)}{(148.53,-100.6)}{(112.05,-97.67)}{(312.52,-97.37)}{(391.57,-97.97)}{(352.05,-97.67)}}%
				\orbitFrame{(96.06,99.19)}{(160.98,80.13)}{(68.06,24.16)}{(403.34,42.06)}{(342.69,102.99)}{(311.08,46.52)}%
				{{(73.69,-95.75)}{(151.07,-98.68)}{(112.38,-97.21)}{(310.9,-98.41)}{(393.87,-96.01)}{(352.38,-97.21)}}%
				\orbitFrame{(94.08,99.58)}{(162.99,79.81)}{(67.98,24.78)}{(405.49,41.81)}{(340.79,102.31)}{(311.57,47.96)}%
				{{(72.03,-96.76)}{(153.41,-96.75)}{(112.72,-96.75)}{(309.47,-99.45)}{(395.97,-94.06)}{(352.72,-96.75)}}%
				\orbitFrame{(92.24,99.9)}{(164.83,79.51)}{(67.93,25.4)}{(407.48,41.6)}{(338.97,101.59)}{(312.08,49.38)}%
				{{(70.56,-97.77)}{(155.56,-94.82)}{(113.06,-96.3)}{(308.21,-100.48)}{(397.9,-92.12)}{(353.06,-96.3)}}%
				\orbitFrame{(90.33,100.17)}{(166.72,79.18)}{(67.9,26.09)}{(409.52,41.4)}{(337.02,100.73)}{(312.68,50.93)}%
				{{(69.26,-98.78)}{(157.53,-92.9)}{(113.39,-95.84)}{(307.12,-101.49)}{(399.67,-90.19)}{(353.39,-95.84)}}%
				\orbitFrame{(88.53,100.38)}{(168.47,78.87)}{(67.9,26.79)}{(411.4,41.23)}{(335.15,99.81)}{(313.29,52.48)}%
				{{(68.11,-99.78)}{(159.35,-90.98)}{(113.73,-95.38)}{(306.17,-102.48)}{(401.29,-88.29)}{(353.73,-95.38)}}%
				\orbitFrame{(86.66,100.53)}{(170.26,78.54)}{(67.93,27.56)}{(413.33,41.07)}{(333.15,98.73)}{(314,54.19)}%
				{{(67.12,-100.77)}{(161.02,-89.09)}{(114.07,-94.93)}{(305.37,-103.45)}{(402.77,-86.4)}{(354.07,-94.93)}}%
				\orbitFrame{(84.91,100.62)}{(171.92,78.22)}{(67.98,28.33)}{(415.12,40.93)}{(331.21,97.58)}{(314.73,55.9)}%
				{{(66.27,-101.73)}{(162.55,-87.21)}{(114.41,-94.47)}{(304.69,-104.4)}{(404.12,-84.54)}{(354.41,-94.47)}}%
				\orbitFrame{(83.07,100.64)}{(173.62,77.88)}{(68.06,29.19)}{(416.95,40.81)}{(329.13,96.2)}{(315.56,57.82)}%
				{{(65.54,-102.68)}{(163.95,-85.34)}{(114.74,-94.01)}{(304.14,-105.33)}{(405.35,-82.7)}{(354.74,-94.01)}}%
				\orbitFrame{(81.35,100.61)}{(175.19,77.55)}{(68.15,30.04)}{(418.63,40.71)}{(327.1,94.72)}{(316.41,59.77)}%
				{{(64.94,-103.61)}{(165.22,-83.5)}{(115.08,-93.56)}{(303.71,-106.23)}{(406.45,-80.88)}{(355.08,-93.56)}}%
				\orbitFrame{(79.64,100.51)}{(176.73,77.22)}{(68.27,30.93)}{(420.28,40.62)}{(325.03,93.03)}{(317.33,61.89)}%
				{{(64.46,-104.51)}{(166.38,-81.69)}{(115.42,-93.1)}{(303.39,-107.1)}{(407.44,-79.1)}{(355.42,-93.1)}}%
				\orbitFrame{(77.85,100.34)}{(178.31,76.87)}{(68.41,31.91)}{(421.96,40.55)}{(322.79,90.92)}{(318.38,64.37)}%
				{{(64.08,-105.39)}{(167.43,-79.9)}{(115.76,-92.64)}{(303.19,-107.94)}{(408.32,-77.35)}{(355.76,-92.64)}}%
				\orbitFrame{(76.16,100.11)}{(179.78,76.53)}{(68.57,32.89)}{(423.52,40.5)}{(320.61,88.52)}{(319.44,67.03)}%
				{{(63.82,-106.24)}{(168.37,-78.13)}{(116.09,-92.18)}{(303.08,-108.75)}{(409.1,-75.62)}{(356.09,-92.18)}}%
				\orbitFrame{(74.4,99.8)}{(181.28,76.17)}{(68.76,33.97)}{(425.12,40.45)}{(319.38,86.92) -- (318.3,85.25)}{(320.59,70.42)}%
				{{(63.66,-107.06)}{(169.21,-76.4)}{(116.43,-91.73)}{(303.08,-109.53)}{(409.78,-73.93)}{(356.43,-91.73)}}%
				\orbitFrame{(72.74,99.43)}{(182.68,75.82)}{(68.96,35.03)}{(426.59,40.43)}{(317.16,83.01) -- (316.77,81.94) -- (316.46,80.73)}{(321.19,72.86) -- (321.42,74.76)}%
				{{(63.59,-107.85)}{(169.94,-74.69)}{(116.77,-91.27)}{(303.18,-110.27)}{(410.36,-72.27)}{(356.77,-91.27)}}%
				\orbitFrame{(71.01,98.96)}{(184.12,75.45)}{(69.19,36.21)}{(428.11,40.41)}{(316.32,79.7) -- (316.34,78.56) -- (316.49,77.75) -- (316.81,76.93) -- (317.32,76.17) -- (317.98,75.55) -- (318.73,75.11) -- (319.86,74.72)}{(321.43,75.7) -- (321.31,76.74) -- (321.12,77.47) -- (320.8,78.2) -- (320.32,78.89) -- (319.72,79.46) -- (319.06,79.9) -- (318.05,80.33)}%
				{{(63.62,-108.62)}{(170.59,-73.01)}{(117.1,-90.81)}{(303.37,-110.99)}{(410.84,-70.64)}{(357.1,-90.81)}}%
				\orbitFrame{(69.38,98.44)}{(185.44,75.09)}{(69.42,37.38)}{(429.5,40.41)}{(320.93,74.55) -- (322.22,74.53) -- (323.67,74.69) -- (325.2,75.02)}{(317.1,80.58) -- (315.93,80.75) -- (314.61,80.82) -- (313.19,80.8)}%
				{{(63.75,-109.35)}{(171.14,-71.36)}{(117.44,-90.36)}{(303.65,-111.66)}{(411.23,-69.05)}{(357.44,-90.36)}}%
				\orbitFrame{(67.68,97.8)}{(186.81,74.71)}{(69.68,38.66)}{(430.94,40.43)}{(327.2,75.64) -- (329.13,76.44)}{(311.51,80.67) -- (309.45,80.4)}%
				{{(63.97,-110.05)}{(171.59,-69.75)}{(117.78,-89.9)}{(304.03,-112.31)}{(411.53,-67.49)}{(357.78,-89.9)}}%
				\orbitFrame{(66.09,97.1)}{(188.08,74.35)}{(69.94,39.94)}{(432.26,40.45)}{(332.11,77.96)}{(306.52,79.88)}%
				{{(64.27,-110.72)}{(171.96,-68.16)}{(118.12,-89.44)}{(304.5,-112.91)}{(411.74,-65.98)}{(358.12,-89.44)}}%
				\orbitFrame{(64.43,96.27)}{(189.39,73.96)}{(70.23,41.35)}{(433.62,40.49)}{(334.78,79.6)}{(303.83,79.29)}%
				{{(64.66,-111.36)}{(172.25,-66.62)}{(118.45,-88.99)}{(305.05,-113.48)}{(411.86,-64.5)}{(358.45,-88.99)}}%
				\orbitFrame{(62.89,95.38)}{(190.59,73.6)}{(70.51,42.74)}{(434.87,40.54)}{(337.01,81.15)}{(301.55,78.73)}%
				{{(65.14,-111.96)}{(172.45,-65.1)}{(118.79,-88.53)}{(305.69,-114)}{(411.9,-63.06)}{(358.79,-88.53)}}%
				\orbitFrame{(61.29,94.33)}{(191.84,73.2)}{(70.82,44.28)}{(436.16,40.6)}{(339.12,82.76)}{(299.34,78.15)}%
				{{(65.7,-112.52)}{(172.56,-63.63)}{(119.13,-88.07)}{(306.41,-114.49)}{(411.85,-61.66)}{(359.13,-88.07)}}%
				\orbitFrame{(59.81,93.23)}{(192.99,72.83)}{(71.11,45.82)}{(437.34,40.68)}{(340.96,84.26)}{(297.41,77.62)}%
				{{(66.34,-113.04)}{(172.59,-62.19)}{(119.47,-87.62)}{(307.22,-114.93)}{(411.72,-60.3)}{(359.47,-87.62)}}%
				\orbitFrame{(58.37,92)}{(194.11,72.45)}{(71.39,47.43)}{(438.49,40.76)}{(342.66,85.73)}{(295.61,77.1)}%
				{{(67.06,-113.53)}{(172.54,-60.79)}{(119.8,-87.16)}{(308.11,-115.33)}{(411.5,-58.99)}{(359.8,-87.16)}}%
				\orbitFrame{(56.9,90.56)}{(195.26,72.05)}{(71.69,49.21)}{(439.67,40.87)}{(344.34,87.25)}{(293.82,76.57)}%
				{{(67.87,-113.97)}{(172.42,-59.43)}{(120.14,-86.7)}{(309.08,-115.69)}{(411.2,-57.72)}{(360.14,-86.7)}}%
				\orbitFrame{(55.58,89.05)}{(196.33,71.67)}{(71.95,50.99)}{(440.76,40.98)}{(345.83,88.66)}{(292.22,76.08)}%
				{{(68.75,-114.38)}{(172.21,-58.11)}{(120.48,-86.24)}{(310.14,-115.99)}{(410.82,-56.49)}{(360.48,-86.24)}}%
				\orbitFrame{(54.26,87.28)}{(197.43,71.26)}{(72.2,52.97)}{(441.88,41.11)}{(347.32,90.11)}{(290.62,75.59)}%
				{{(69.71,-114.74)}{(171.92,-56.84)}{(120.82,-85.79)}{(311.28,-116.25)}{(410.35,-55.32)}{(360.82,-85.79)}}%
				\orbitFrame{(53.12,85.43)}{(198.44,70.88)}{(72.39,54.96)}{(442.9,41.25)}{(348.66,91.46)}{(289.18,75.13)}%
				{{(70.75,-115.06)}{(171.55,-55.6)}{(121.15,-85.33)}{(312.5,-116.46)}{(409.81,-54.2)}{(361.15,-85.33)}}%
				\orbitFrame{(52.06,83.28)}{(199.48,70.47)}{(72.53,57.18)}{(443.95,41.4)}{(350.01,92.86)}{(287.73,74.67)}%
				{{(71.87,-115.33)}{(171.11,-54.42)}{(121.49,-84.87)}{(313.8,-116.62)}{(409.18,-53.13)}{(361.49,-84.87)}}%
				\orbitFrame{(51.24,81.02)}{(200.44,70.08)}{(72.58,59.41)}{(444.92,41.56)}{(351.24,94.16)}{(286.42,74.25)}%
				{{(73.07,-115.55)}{(170.59,-53.28)}{(121.83,-84.42)}{(315.19,-116.72)}{(408.46,-52.12)}{(361.83,-84.42)}}%
				\orbitFrame{(50.62,78.39)}{(201.42,69.67)}{(72.5,61.91)}{(445.91,41.75)}{(352.48,95.5)}{(285.1,73.81)}%
				{{(74.34,-115.72)}{(169.99,-52.2)}{(122.16,-83.96)}{(316.66,-116.76)}{(407.67,-51.16)}{(362.16,-83.96)}}%
				\orbitFrame{(50.44,77.06) -- (50.36,75.67)}{(202.33,69.28)}{(72.25,64.43)}{(446.81,41.93)}{(353.61,96.74)}{(283.89,73.42)}%
				{{(75.7,-115.84)}{(169.31,-51.16)}{(122.5,-83.5)}{(318.21,-116.74)}{(406.79,-50.26)}{(362.5,-83.5)}}%
				\orbitFrame{(50.4,74.06) -- (50.56,72.57)}{(203.26,68.87)}{(71.72,67.22)}{(447.74,42.14)}{(354.77,98.03)}{(282.67,73.01)}%
				{{(77.13,-115.91)}{(168.55,-50.19)}{(122.84,-83.05)}{(319.86,-116.66)}{(405.82,-49.43)}{(362.84,-83.05)}}%
				\orbitFrame{(50.88,71.03) -- (51.37,69.48)}{(204.12,68.47)}{(71.34,68.58) -- (70.87,69.95)}{(448.6,42.35)}{(355.83,99.22)}{(281.56,72.64)}%
				{{(78.65,-115.91)}{(167.71,-49.26)}{(123.18,-82.59)}{(321.58,-116.51)}{(404.77,-48.67)}{(363.18,-82.59)}}%
				\orbitFrame{(52.15,67.76) -- (53.06,66.25)}{(205,68.06)}{(70.21,71.47) -- (69.49,72.82)}{(449.47,42.59)}{(356.91,100.46)}{(280.43,72.26)}%
				{{(80.24,-115.86)}{(166.79,-48.4)}{(123.51,-82.13)}{(323.4,-116.29)}{(403.63,-47.98)}{(363.51,-82.13)}}%
				\orbitFrame{(54.19,64.84) -- (55.53,63.55)}{(205.81,67.67)}{(68.65,74.11) -- (67.68,75.32)}{(450.26,42.82)}{(357.91,101.6)}{(279.41,71.91)}%
				{{(81.92,-115.74)}{(165.78,-47.61)}{(123.85,-81.68)}{(325.3,-115.99)}{(402.4,-47.36)}{(363.85,-81.68)}}%
				\orbitFrame{(57.05,62.44) -- (58.72,61.54)}{(206.59,67.28)}{(66.61,76.42) -- (65.46,77.4)}{(451.04,43.07)}{(358.88,102.73)}{(278.41,71.57)}%
				{{(83.68,-115.56)}{(164.7,-46.88)}{(124.19,-81.22)}{(327.3,-115.61)}{(401.08,-46.83)}{(364.19,-81.22)}}%
				\orbitFrame{(60.48,60.86) -- (62.5,60.36)}{(207.4,66.87)}{(64.25,78.25) -- (62.88,79.04)}{(451.82,43.34)}{(359.88,103.89)}{(277.4,71.22)}%
				{{(85.52,-115.3)}{(163.53,-46.22)}{(124.53,-80.76)}{(329.39,-115.14)}{(399.66,-46.38)}{(364.53,-80.76)}}%
				\orbitFrame{(64.33,60.14) -- (66.13,60.09)}{(208.14,66.49)}{(61.65,79.61) -- (60.43,80.07)}{(452.54,43.61)}{(360.8,104.97)}{(276.48,70.91)}%
				{{(87.45,-114.97)}{(162.27,-45.64)}{(124.86,-80.3)}{(331.58,-114.58)}{(398.15,-46.03)}{(364.86,-80.3)}}%
				\orbitFrame{(67.89,60.21) -- (69.78,60.51)}{(208.9,66.08)}{(57.97,80.75)}{(453.28,43.91)}{(361.75,106.09)}{(275.54,70.58)}%
				{{(89.47,-114.56)}{(160.93,-45.14)}{(125.2,-79.85)}{(333.86,-113.91)}{(396.54,-45.78)}{(365.2,-79.85)}}%
				\orbitFrame{(71.42,60.89) -- (72.99,61.37)}{(209.6,65.69)}{(55.81,81.11)}{(453.95,44.21)}{(362.64,107.12)}{(274.68,70.28)}%
				{{(91.58,-114.06)}{(159.5,-44.72)}{(125.54,-79.39)}{(336.25,-113.13)}{(394.82,-45.65)}{(365.54,-79.39)}}%
				\orbitFrame{(74.5,61.93) -- (76.09,62.63)}{(210.31,65.29)}{(53.72,81.28)}{(454.63,44.53)}{(363.55,108.2)}{(273.8,69.98)}%
				{{(93.78,-113.46)}{(157.97,-44.41)}{(125.87,-78.93)}{(338.75,-112.23)}{(393,-45.64)}{(365.87,-78.93)}}%
				\orbitFrame{(78.78,64.06)}{(210.96,64.9)}{(51.91,81.3)}{(455.25,44.85)}{(364.4,109.19)}{(273,69.7)}%
				{{(96.08,-112.76)}{(156.35,-44.19)}{(126.21,-78.48)}{(341.36,-111.19)}{(391.06,-45.76)}{(366.21,-78.48)}}%
				\orbitFrame{(81.36,65.73)}{(211.63,64.5)}{(50.16,81.22)}{(455.88,45.2)}{(365.27,110.22)}{(272.18,69.41)}%
				{{(98.47,-111.95)}{(154.63,-44.09)}{(126.55,-78.02)}{(344.09,-110)}{(389.01,-46.04)}{(366.55,-78.02)}}%
				\orbitFrame{(83.61,67.42)}{(212.24,64.12)}{(48.64,81.07)}{(456.45,45.55)}{(366.09,111.18)}{(271.44,69.15)}%
				{{(100.97,-111.02)}{(152.8,-44.11)}{(126.89,-77.56)}{(346.94,-108.63)}{(386.83,-46.5)}{(366.89,-77.56)}}%
				\orbitFrame{(85.78,69.29)}{(212.86,63.72)}{(47.18,80.87)}{(457.03,45.93)}{(366.94,112.17)}{(270.67,68.88)}%
				{{(103.57,-109.94)}{(150.87,-44.27)}{(127.22,-77.11)}{(349.92,-107.05)}{(384.53,-47.16)}{(367.22,-77.11)}}%
				\orbitFrame{(87.69,71.11)}{(213.42,63.34)}{(45.91,80.65)}{(457.55,46.3)}{(367.73,113.08)}{(269.97,68.63)}%
				{{(106.29,-108.71)}{(148.83,-44.59)}{(127.56,-76.65)}{(353.04,-105.24)}{(382.08,-48.06)}{(367.56,-76.65)}}%
				\orbitFrame{(89.54,73.08)}{(214,62.94)}{(44.67,80.39)}{(458.08,46.7)}{(368.55,114.03)}{(269.26,68.38)}%
				{{(109.12,-107.31)}{(146.67,-45.08)}{(127.9,-76.19)}{(356.3,-103.15)}{(379.5,-49.24)}{(367.9,-76.19)}}%
				\orbitFrame{(91.17,74.96)}{(214.52,62.56)}{(43.59,80.13)}{(458.56,47.09)}{(369.32,114.91)}{(268.61,68.15)}%
				{{(112.08,-105.7)}{(144.39,-45.77)}{(128.24,-75.74)}{(359.71,-100.7)}{(376.76,-50.77)}{(368.24,-75.74)}}%
				\orbitFrame{(92.69,76.85)}{(215.02,62.19)}{(42.6,79.86)}{(459.01,47.5)}{(370.08,115.77)}{(267.98,67.93)}%
				{{(115.16,-103.86)}{(141.99,-46.7)}{(128.57,-75.28)}{(363.27,-97.8)}{(373.87,-52.75)}{(368.57,-75.28)}}%
				\orbitFrame{(94.19,78.85)}{(215.53,61.8)}{(41.63,79.57)}{(459.47,47.94)}{(370.86,116.66)}{(267.34,67.7)}%
				{{(118.38,-101.73)}{(139.45,-47.92)}{(128.91,-74.82)}{(365.22,-96.03) -- (366.97,-94.3)}{(372.28,-54.04) -- (370.85,-55.34)}{(368.91,-74.82)}}%
				\orbitFrame{(95.52,80.75)}{(215.99,61.43)}{(40.79,79.29)}{(459.87,48.37)}{(371.6,117.48)}{(266.75,67.49)}%
				{{(121.73,-99.24)}{(136.77,-49.48)}{(129.25,-74.36)}{(368.97,-92.11) -- (370.74,-89.93)}{(369.21,-57.04) -- (367.75,-58.8)}{(369.25,-74.36)}}%
				\orbitFrame{(96.83,82.75)}{(216.45,61.05)}{(39.97,79)}{(460.28,48.84)}{(372.37,118.33)}{(266.15,67.28)}%
				{{(125.21,-96.32)}{(133.96,-51.5)}{(129.59,-73.91)}{(372.71,-87.1) -- (374.33,-84.19)}{(366.15,-61.14) -- (364.84,-63.62)}{(369.59,-73.91)}}%
				\orbitFrame{(98,84.63)}{(216.86,60.69)}{(39.26,78.73)}{(460.65,49.3)}{(373.09,119.12)}{(265.6,67.09)}%
				{{(127.11,-94.53) -- (128.81,-92.8)}{(132.42,-52.8) -- (131.04,-54.11)}{(129.92,-73.45)}{(375.29,-81.98) -- (375.93,-80.02) -- (376.35,-78.15) -- (376.55,-76.14)}{(364.09,-65.55) -- (363.62,-67.29) -- (363.35,-68.96) -- (363.29,-70.77)}{(369.92,-73.45)}}%
				\orbitFrame{(99.15,86.61)}{(217.28,60.31)}{(38.57,78.44)}{(461,49.79)}{(373.84,119.93)}{(265.05,66.89)}%
				{{(130.74,-90.6) -- (132.44,-88.43)}{(129.47,-55.81) -- (128.08,-57.56)}{(130.26,-72.99)}{(376.55,-74.93) -- (376.44,-73.71) -- (376.21,-72.47) -- (375.84,-71.26) -- (375.35,-70.09) -- (374.73,-68.99) -- (374.02,-67.98) -- (373.23,-67.07)}{(363.38,-71.85) -- (363.57,-72.97) -- (363.89,-74.08) -- (364.34,-75.19) -- (364.92,-76.24) -- (365.62,-77.23) -- (366.42,-78.13) -- (367.29,-78.92)}{(370.26,-72.99)}}%
				\orbitFrame{(100.19,88.46)}{(217.65,59.95)}{(37.97,78.18)}{(461.32,50.27)}{(374.55,120.68)}{(264.54,66.71)}%
				{{(134.31,-85.62) -- (135.84,-82.76)}{(126.57,-59.88) -- (125.36,-62.32)}{(130.6,-72.54)}{(371.73,-65.72) -- (370.17,-64.66) -- (368.4,-63.74) -- (366.27,-62.91)}{(368.94,-80.07) -- (370.64,-80.93) -- (372.58,-81.62) -- (374.93,-82.16)}{(370.6,-72.54)}}%
				\orbitFrame{(101.22,90.41)}{(218.03,59.58)}{(37.39,77.91)}{(461.64,50.8)}{(375.29,121.45)}{(264.02,66.52)}%
				{{(136.65,-80.82) -- (137.33,-78.7) -- (137.71,-76.91) -- (137.92,-74.99)}{(124.67,-64.19) -- (124.25,-65.86) -- (124.01,-67.45) -- (123.95,-69.17)}{(130.93,-72.08)}{(364.84,-62.49) -- (363.28,-62.14) -- (360.21,-61.71)}{(376.5,-82.38) -- (378.23,-82.5) -- (379.88,-82.52) -- (381.66,-82.45)}{(370.93,-72.08)}}%
				\orbitFrame{(102.14,92.23)}{(218.36,59.24)}{(36.89,77.66)}{(461.91,51.3)}{(375.98,122.17)}{(263.55,66.36)}%
				{{(137.93,-73.85) -- (137.85,-72.69) -- (137.67,-71.52) -- (137.38,-70.35) -- (136.98,-69.21) -- (136.47,-68.12) -- (135.86,-67.09) -- (135.16,-66.15)}{(124.06,-70.45) -- (124.24,-71.51) -- (124.53,-72.57) -- (124.94,-73.61) -- (125.91,-75.36) -- (126.6,-76.27) -- (127.38,-77.1)}{(131.27,-71.62)}{(357.76,-61.58) -- (355.21,-61.62)}{(384.43,-82.15) -- (387.33,-81.63)}{(371.27,-71.62)}}%
				\orbitFrame{(103.07,94.14)}{(218.69,58.88)}{(36.41,77.41)}{(462.17,51.85)}{(376.71,122.9)}{(263.08,66.19)}%
				{{(133.81,-64.71) -- (132.36,-63.53) -- (130.67,-62.47) -- (128.59,-61.49)}{(128.88,-78.34) -- (130.47,-79.31) -- (132.33,-80.14) -- (134.62,-80.84)}{(131.61,-71.17)}{(353.15,-61.77) -- (351,-62.03)}{(389.71,-81.05) -- (392.22,-80.3)}{(371.61,-71.17)}}%
				\orbitFrame{(103.9,95.92)}{(218.98,58.54)}{(36,77.17)}{(462.4,52.38)}{(377.39,123.58)}{(262.64,66.03)}%
				{{(127.19,-60.98) -- (125.64,-60.53) -- (122.57,-59.93)}{(136.18,-81.15) -- (137.89,-81.38) -- (139.54,-81.48) -- (141.32,-81.49)}{(131.95,-70.71)}{(347.38,-62.72)}{(394.3,-79.58) -- (396.52,-78.7)}{(371.95,-70.71)}}%
				\orbitFrame{(104.73,97.78)}{(219.26,58.19)}{(35.61,76.94)}{(462.62,52.96)}{(378.1,124.28)}{(262.2,65.88)}%
				{{(120.1,-59.67) -- (117.54,-59.6)}{(144.1,-81.32) -- (147.03,-80.9)}{(132.28,-70.25)}{(344.23,-63.56)}{(400.34,-76.95)}{(372.28,-70.25)}}%
				\orbitFrame{(105.47,99.53)}{(219.51,57.86)}{(35.28,76.72)}{(462.81,53.52)}{(378.78,124.93)}{(261.8,65.73)}%
				{{(115.46,-59.67) -- (113.27,-59.86)}{(149.43,-80.41) -- (151.97,-79.73)}{(132.62,-69.8)}{(341.46,-64.49)}{(403.78,-75.1)}{(372.62,-69.8)}}%
				\orbitFrame{(106.18,101.25)}{(219.75,57.53)}{(34.99,76.52)}{(462.97,54.09)}{(379.44,125.56)}{(261.42,65.6)}%
				{{(109.6,-60.42)}{(154.07,-79.07) -- (156.31,-78.25)}{(132.96,-69.34)}{(339.01,-65.48)}{(406.9,-73.2)}{(372.96,-69.34)}}%
				\orbitFrame{(106.9,103.04)}{(219.97,57.2)}{(34.72,76.31)}{(463.12,54.7)}{(380.14,126.21)}{(261.03,65.46)}%
				{{(106.4,-61.17)}{(160.19,-76.59)}{(133.3,-68.88)}{(336.85,-66.5)}{(409.74,-71.26)}{(373.3,-68.88)}}%
				\orbitFrame{(107.54,104.71)}{(220.16,56.88)}{(34.5,76.12)}{(463.24,55.3)}{(380.81,126.8)}{(260.68,65.33)}%
				{{(103.58,-62.04)}{(163.69,-74.81)}{(133.63,-68.42)}{(334.93,-67.54)}{(412.34,-69.31)}{(373.63,-68.42)}}%
				\orbitFrame{(108.19,106.46)}{(220.34,56.56)}{(34.31,75.94)}{(463.34,55.95)}{(381.5,127.41)}{(260.32,65.21)}%
				{{(101.08,-62.97)}{(166.86,-72.97)}{(133.97,-67.97)}{(333.23,-68.58)}{(414.71,-67.35)}{(373.97,-67.97)}}%
				\orbitFrame{(108.78,108.08)}{(220.49,56.26)}{(34.15,75.77)}{(463.41,56.57)}{(382.15,127.97)}{(260,65.09)}%
				{{(98.87,-63.94)}{(169.75,-71.08)}{(134.31,-67.51)}{(331.73,-69.62)}{(416.89,-65.4)}{(374.31,-67.51)}}%
				\orbitFrame{(109.37,109.77)}{(220.64,55.94)}{(34.02,75.61)}{(463.46,57.24)}{(382.84,128.54)}{(259.68,64.98)}%
				{{(96.9,-64.94)}{(172.39,-69.17)}{(134.64,-67.05)}{(330.4,-70.65)}{(418.89,-63.45)}{(374.64,-67.05)}}%
				\orbitFrame{(109.9,111.35)}{(220.75,55.65)}{(33.93,75.46)}{(463.49,57.9)}{(383.49,129.07)}{(259.39,64.88)}%
				{{(95.15,-65.95)}{(174.81,-67.24)}{(134.98,-66.6)}{(329.25,-71.67)}{(420.72,-61.52)}{(374.98,-66.6)}}%
				\orbitFrame{(110.44,112.99)}{(220.85,55.36)}{(33.87,75.32)}{(463.5,58.6)}{(384.18,129.6)}{(259.1,64.77)}%
				{{(93.6,-66.97)}{(177.04,-65.31)}{(135.32,-66.14)}{(328.24,-72.67)}{(422.39,-59.61)}{(375.32,-66.14)}}%
				\orbitFrame{(110.92,114.51)}{(220.93,55.08)}{(33.83,75.19)}{(463.48,59.28)}{(384.82,130.09)}{(258.84,64.68)}%
				{{(92.22,-67.98)}{(179.09,-63.39)}{(135.66,-65.68)}{(327.38,-73.65)}{(423.93,-57.71)}{(375.66,-65.68)}}%
				\orbitFrame{(111.41,116.1)}{(220.99,54.79)}{(33.83,75.07)}{(463.44,60.01)}{(385.5,130.59)}{(258.59,64.59)}%
				{{(91.01,-68.98)}{(180.98,-61.47)}{(135.99,-65.23)}{(326.66,-74.61)}{(425.33,-55.84)}{(375.99,-65.23)}}%
				\orbitFrame{(111.85,117.58)}{(221.03,54.53)}{(33.85,74.96)}{(463.38,60.72)}{(386.15,131.05)}{(258.36,64.51)}%
				{{(89.95,-69.98)}{(182.71,-59.56)}{(136.33,-64.77)}{(326.06,-75.55)}{(426.6,-53.99)}{(376.33,-64.77)}}%
				\orbitFrame{(112.3,119.11)}{(221.06,54.25)}{(33.9,74.86)}{(463.29,61.49)}{(386.83,131.51)}{(258.13,64.43)}%
				{{(89.04,-70.95)}{(184.3,-57.67)}{(136.67,-64.31)}{(325.59,-76.46)}{(427.75,-52.17)}{(376.67,-64.31)}}%
				\orbitFrame{(112.7,120.53)}{(221.06,54)}{(33.97,74.77)}{(463.18,62.23)}{(387.47,131.93)}{(257.93,64.36)}%
				{{(88.26,-71.91)}{(185.75,-55.8)}{(137.01,-63.86)}{(325.23,-77.34)}{(428.79,-50.37)}{(377.01,-63.86)}}%
				\orbitFrame{(113.09,121.93)}{(221.05,53.76)}{(34.07,74.7)}{(463.05,62.98)}{(388.11,132.33)}{(257.74,64.29)}%
				{{(87.6,-72.84)}{(187.08,-53.95)}{(137.34,-63.4)}{(324.98,-78.19)}{(429.71,-48.61)}{(377.34,-63.4)}}%
				\orbitFrame{(113.48,123.38)}{(221.02,53.5)}{(34.2,74.63)}{(462.88,63.79)}{(388.79,132.74)}{(257.56,64.23)}%
				{{(87.07,-73.75)}{(188.29,-52.13)}{(137.68,-62.94)}{(324.83,-79.01)}{(430.53,-46.87)}{(377.68,-62.94)}}%
				\orbitFrame{(113.83,124.73)}{(220.97,53.27)}{(34.35,74.57)}{(462.7,64.58)}{(389.44,133.11)}{(257.4,64.17)}%
				{{(86.65,-74.64)}{(189.39,-50.33)}{(138.02,-62.48)}{(324.79,-79.8)}{(431.25,-45.16)}{(378.02,-62.48)}}%
				\orbitFrame{(114.18,126.13)}{(220.9,53.03)}{(34.53,74.52)}{(462.49,65.42)}{(390.12,133.48)}{(257.24,64.12)}%
				{{(86.33,-75.51)}{(190.38,-48.55)}{(138.36,-62.03)}{(324.85,-80.56)}{(431.86,-43.49)}{(378.36,-62.03)}}%
				\orbitFrame{(114.5,127.42)}{(220.82,52.82)}{(34.73,74.49)}{(462.26,66.24)}{(390.77,133.81)}{(257.11,64.07)}%
				{{(86.13,-76.34)}{(191.26,-46.8)}{(138.69,-61.57)}{(325,-81.29)}{(432.38,-41.85)}{(378.69,-61.57)}}%
				\orbitFrame{(114.82,128.77)}{(220.71,52.59)}{(34.96,74.46)}{(461.99,67.12)}{(391.45,134.13)}{(256.99,64.03)}%
				{{(86.02,-77.15)}{(192.04,-45.08)}{(139.03,-61.11)}{(325.25,-81.98)}{(432.81,-40.25)}{(379.03,-61.11)}}%
				\orbitFrame{(115.11,130.01)}{(220.6,52.39)}{(35.2,74.44)}{(461.71,67.98)}{(392.1,134.43)}{(256.88,63.99)}%
				{{(86.01,-77.93)}{(192.73,-43.39)}{(139.37,-60.66)}{(325.59,-82.64)}{(433.14,-38.68)}{(379.37,-60.66)}}%
				\orbitFrame{(115.39,131.3)}{(220.46,52.18)}{(35.47,74.44)}{(461.39,68.89)}{(392.79,134.71)}{(256.78,63.96)}%
				{{(86.09,-78.67)}{(193.32,-41.73)}{(139.7,-60.2)}{(326.02,-83.26)}{(433.39,-37.14)}{(379.7,-60.2)}}%
				\orbitFrame{(115.65,132.49)}{(220.31,51.99)}{(35.76,74.44)}{(461.06,69.78)}{(393.45,134.97)}{(256.71,63.93)}%
				{{(86.27,-79.39)}{(193.81,-40.1)}{(140.04,-59.74)}{(326.54,-83.84)}{(433.54,-35.65)}{(380.04,-59.74)}}%
				\orbitFrame{(115.91,133.72)}{(220.13,51.8)}{(36.08,74.46)}{(460.68,70.74)}{(394.14,135.21)}{(256.64,63.91)}%
				{{(86.54,-80.07)}{(194.22,-38.5)}{(140.38,-59.29)}{(327.15,-84.38)}{(433.61,-34.19)}{(380.38,-59.29)}}%
				\orbitFrame{(116.14,134.86)}{(219.95,51.63)}{(36.41,74.48)}{(460.3,71.66)}{(394.81,135.43)}{(256.58,63.89)}%
				{{(86.89,-80.72)}{(194.54,-36.94)}{(140.72,-58.83)}{(327.84,-84.88)}{(433.6,-32.78)}{(380.72,-58.83)}}%
				\orbitFrame{(116.37,136.03)}{(219.74,51.45)}{(36.78,74.51)}{(459.86,72.66)}{(395.51,135.63)}{(256.54,63.88)}%
				{{(87.33,-81.34)}{(194.78,-35.41)}{(141.05,-58.37)}{(328.61,-85.34)}{(433.5,-31.4)}{(381.05,-58.37)}}%
				\orbitFrame{(116.58,137.12)}{(219.52,51.29)}{(37.15,74.56)}{(459.42,73.63)}{(396.19,135.8)}{(256.52,63.87)}%
				{{(87.85,-81.92)}{(194.93,-33.92)}{(141.39,-57.92)}{(329.47,-85.76)}{(433.31,-30.07)}{(381.39,-57.92)}}%
				\orbitFrame{(116.77,138.18)}{(219.29,51.14)}{(37.54,74.61)}{(458.95,74.61)}{(396.86,135.96)}{(256.5,63.87)}%
				{{(88.46,-82.46)}{(195,-32.46)}{(141.73,-57.46)}{(330.41,-86.13)}{(433.05,-28.79)}{(381.73,-57.46)}}%
				\orbitFrame{(116.96,139.27)}{(219.03,50.99)}{(37.97,74.68)}{(458.43,75.67)}{(397.59,136.09)}{(256.5,63.87)}%
				{{(89.14,-82.96)}{(194.99,-31.04)}{(142.07,-57)}{(331.43,-86.46)}{(432.7,-27.55)}{(382.07,-57)}}%
				\orbitFrame{(117.13,140.28)}{(218.77,50.85)}{(38.4,74.75)}{(457.9,76.7)}{(398.28,136.2)}{(256.51,63.88)}%
				{{(89.91,-83.42)}{(194.89,-29.67)}{(142.4,-56.54)}{(332.54,-86.74)}{(432.26,-26.35)}{(382.4,-56.54)}}%
				\orbitFrame{(117.29,141.32)}{(218.47,50.71)}{(38.87,74.84)}{(457.31,77.82)}{(399.02,136.29)}{(256.54,63.89)}%
				{{(90.76,-83.85)}{(194.72,-28.33)}{(142.74,-56.09)}{(333.73,-86.96)}{(431.75,-25.21)}{(382.74,-56.09)}}%
				\orbitFrame{(117.44,142.27)}{(218.17,50.59)}{(39.35,74.93)}{(456.72,78.89)}{(399.72,136.35)}{(256.58,63.9)}%
				{{(91.69,-84.23)}{(194.47,-27.03)}{(143.08,-55.63)}{(335,-87.14)}{(431.15,-24.12)}{(383.08,-55.63)}}%
				\orbitFrame{(117.58,143.25)}{(217.84,50.47)}{(39.86,75.04)}{(456.06,80.06)}{(400.48,136.38)}{(256.63,63.92)}%
				{{(92.69,-84.56)}{(194.14,-25.78)}{(143.41,-55.17)}{(336.36,-87.26)}{(430.47,-23.08)}{(383.41,-55.17)}}%
				\orbitFrame{(117.7,144.15)}{(217.52,50.36)}{(40.37,75.15)}{(455.4,81.18)}{(401.2,136.39)}{(256.69,63.95)}%
				{{(93.78,-84.85)}{(193.73,-24.58)}{(143.75,-54.72)}{(337.79,-87.33)}{(429.71,-22.1)}{(383.75,-54.72)}}%
				\orbitFrame{(117.81,145.07)}{(217.15,50.26)}{(40.93,75.28)}{(454.67,82.4)}{(401.98,136.38)}{(256.77,63.98)}%
				{{(94.94,-85.1)}{(193.24,-23.42)}{(144.09,-54.26)}{(339.32,-87.33)}{(428.86,-21.18)}{(384.09,-54.26)}}%
				\orbitFrame{(117.91,145.92)}{(216.79,50.17)}{(41.48,75.42)}{(453.94,83.59)}{(402.73,136.33)}{(256.86,64.01)}%
				{{(96.18,-85.29)}{(192.67,-22.31)}{(144.43,-53.8)}{(340.92,-87.28)}{(427.93,-20.33)}{(384.43,-53.8)}}%
				\orbitFrame{(118,146.78)}{(216.39,50.08)}{(42.08,75.57)}{(453.13,84.87)}{(403.53,136.26)}{(256.96,64.05)}%
				{{(97.5,-85.44)}{(192.03,-21.26)}{(144.76,-53.35)}{(342.62,-87.15)}{(426.91,-19.54)}{(384.76,-53.35)}}%
				\orbitFrame{(118.08,147.57)}{(216,50)}{(42.67,75.72)}{(452.32,86.12)}{(404.31,136.15)}{(257.08,64.09)}%
				{{(98.9,-85.53)}{(191.3,-20.25)}{(145.1,-52.89)}{(344.4,-86.96)}{(425.81,-18.82)}{(385.1,-52.89)}}%
				\orbitFrame{(118.15,148.38)}{(215.57,49.93)}{(43.32,75.89)}{(451.42,87.48)}{(405.14,136.01)}{(257.21,64.14)}%
				{{(100.38,-85.56)}{(190.5,-19.31)}{(145.44,-52.43)}{(346.26,-86.69)}{(424.61,-18.17)}{(385.44,-52.43)}}%
				\orbitFrame{(118.2,149.11)}{(215.14,49.87)}{(43.94,76.07)}{(450.53,88.8)}{(405.95,135.84)}{(257.35,64.19)}%
				{{(101.94,-85.53)}{(189.61,-18.42)}{(145.78,-51.98)}{(348.23,-86.35)}{(423.33,-17.6)}{(385.78,-51.98)}}%
				\orbitFrame{(118.25,149.82)}{(214.7,49.82)}{(44.59,76.25)}{(449.59,90.16)}{(406.78,135.64)}{(257.5,64.24)}%
				{{(103.58,-85.44)}{(188.65,-17.59)}{(146.11,-51.52)}{(350.28,-85.91)}{(421.95,-17.12)}{(386.11,-51.52)}}%
				\orbitFrame{(118.28,150.54)}{(214.21,49.78)}{(45.3,76.46)}{(448.55,91.64)}{(407.67,135.39)}{(257.67,64.31)}%
				{{(105.3,-85.29)}{(187.6,-16.83)}{(146.45,-51.06)}{(352.43,-85.39)}{(420.47,-16.73)}{(386.45,-51.06)}}%
				\orbitFrame{(118.3,151.19)}{(213.74,49.74)}{(45.98,76.66)}{(447.5,93.09)}{(408.55,135.1)}{(257.84,64.37)}%
				{{(107.11,-85.07)}{(186.47,-16.14)}{(146.79,-50.6)}{(354.68,-84.76)}{(418.9,-16.44)}{(386.79,-50.6)}}%
				\orbitFrame{(118.31,151.85)}{(213.22,49.71)}{(46.73,76.89)}{(446.34,94.68)}{(409.5,134.76)}{(258.04,64.44)}%
				{{(109,-84.77)}{(185.25,-15.53)}{(147.13,-50.15)}{(357.03,-84.03)}{(417.23,-16.26)}{(387.13,-50.15)}}%
				\orbitFrame{(118.31,152.44)}{(212.71,49.69)}{(47.45,77.11)}{(445.18,96.24)}{(410.43,134.38)}{(258.24,64.52)}%
				{{(110.98,-84.39)}{(183.95,-14.99)}{(147.46,-49.69)}{(359.48,-83.18)}{(415.44,-16.2)}{(387.46,-49.69)}}%
				\orbitFrame{(118.3,153.04)}{(212.16,49.68)}{(48.24,77.36)}{(443.88,97.96)}{(411.45,133.93)}{(258.47,64.6)}%
				{{(113.05,-83.93)}{(182.55,-14.54)}{(147.8,-49.23)}{(362.05,-82.19)}{(413.55,-16.27)}{(387.8,-49.23)}}%
				\orbitFrame{(118.28,153.57)}{(211.62,49.68)}{(49.01,77.61)}{(442.57,99.66)}{(412.46,133.44)}{(258.69,64.68)}%
				{{(115.21,-83.38)}{(181.07,-14.18)}{(148.14,-48.78)}{(364.73,-81.06)}{(411.55,-16.49)}{(388.14,-48.78)}}%
				\orbitFrame{(118.25,154.11)}{(211.03,49.69)}{(49.84,77.88)}{(441.1,101.54)}{(413.57,132.85)}{(258.94,64.77)}%
				{{(117.46,-82.73)}{(179.49,-13.91)}{(148.47,-48.32)}{(367.53,-79.76)}{(409.42,-16.88)}{(388.47,-48.32)}}%
				\orbitFrame{(118.2,154.58)}{(210.46,49.71)}{(50.64,78.15)}{(439.61,103.43)}{(414.69,132.21)}{(259.19,64.86)}%
				{{(119.81,-81.96)}{(177.81,-13.76)}{(148.81,-47.86)}{(370.46,-78.27)}{(407.17,-17.45)}{(388.81,-47.86)}}%
				\orbitFrame{(118.15,155.05)}{(209.83,49.73)}{(51.51,78.45)}{(437.91,105.55)}{(415.94,131.43)}{(259.47,64.96)}%
				{{(122.27,-81.09)}{(176.03,-13.73)}{(149.15,-47.41)}{(373.52,-76.56)}{(404.78,-18.25)}{(389.15,-47.41)}}%
				\orbitFrame{(118.08,155.46)}{(209.22,49.77)}{(52.36,78.74)}{(436.16,107.72)}{(417.22,130.57)}{(259.75,65.05)}%
				{{(124.82,-80.07)}{(174.15,-13.82)}{(149.49,-46.95)}{(376.73,-74.58)}{(402.25,-19.32)}{(389.49,-46.95)}}%
				\orbitFrame{(118,155.87)}{(208.56,49.81)}{(53.27,79.06)}{(434.11,110.23)}{(418.7,129.48)}{(260.05,65.16)}%
				{{(127.49,-78.92)}{(172.16,-14.07)}{(149.82,-46.49)}{(380.08,-72.28)}{(399.57,-20.7)}{(389.82,-46.49)}}%
				\orbitFrame{(117.91,156.22)}{(207.92,49.87)}{(54.16,79.38)}{(431.92,112.91)}{(420.28,128.22)}{(260.36,65.27)}%
				{{(130.27,-77.59)}{(170.05,-14.48)}{(150.16,-46.04)}{(383.58,-69.58)}{(396.74,-22.49)}{(390.16,-46.04)}}%
				\newframe
				\multiframe{24}{iHold=1+1}{\usebox{\orbitPoster}}%
			\end{animateinline}%
		\end{lrbox}%
		\leavevmode\rlap{\resizebox{\linewidth}{!}{\usebox{\orbitPoster}}}%
		\usebox{\orbitMovie}
		\caption{The proof transforms quantified Boolean formulas (see Methods) into instances of the three-body problem, as illustrated on four inputs:
			\textbf{a}, $\exists X_0\,X_0$ (true); \textbf{b}, $\forall X_0\,X_0$ (false);
			\textbf{c,d}, $\forall X_0\,\exists X_1\,\forall X_2\,Q X_3\,\bigl((X_0\leftrightarrow X_1)\land(X_2\leftrightarrow X_3)\bigr)$, with $Q=\exists$ in \textbf{c} (true) and $Q=\forall$ in \textbf{d} (false). In each pair (\textbf{a,b} or \textbf{c,d}), the gold and red bodies (1 and 2, respectively) finish farther apart for the true formula, so solving the three-body instance accurately enough solves the corresponding formula. The four plots are animated when viewed in a supporting tool (e.g., Adobe Acrobat).}
		\label{fig:orbits}
	\end{figure}
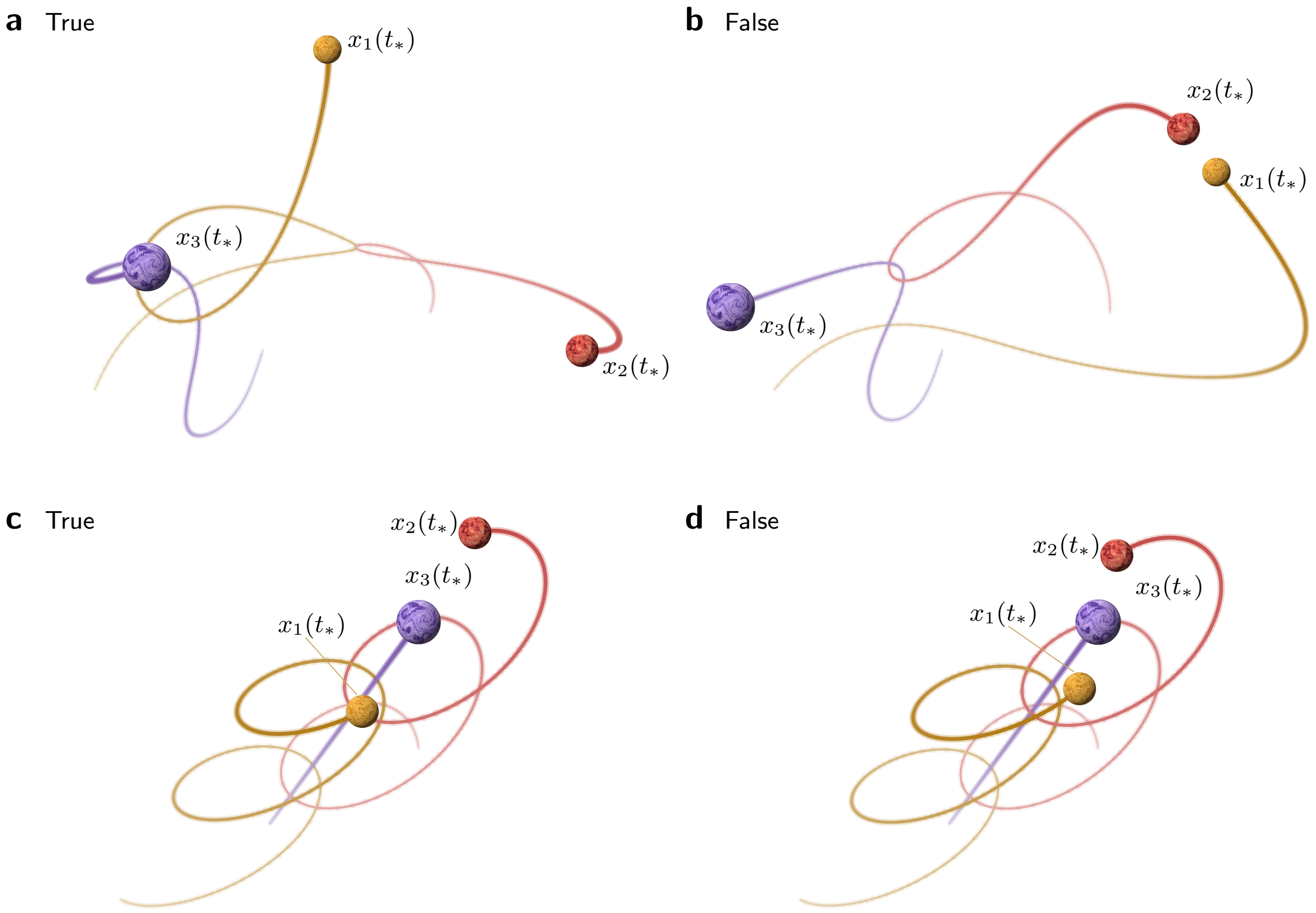
	
	The three-body problem dates back to Newton~\cite{newton} and is among the most fundamental questions in physics: Given the masses, initial positions, and velocities of three bodies, predict their future positions under Newtonian gravity. Having two instead of three bodies enables an explicit and efficient closed formula using Keplerian mechanics, but adding a third body makes the dynamics non-integrable, as first shown by Poincaré more than a century ago~\cite{poincare,tsygvintsev,yagasaki}.
	
	Many signatures of complexity for the three-body problem were established. Small changes in the initial conditions can lead to very different escape times~\cite{lehto-triples,boekholt} and one of the bodies can travel arbitrarily far and return infinitely often~\cite{sitnikov,alekseev,guardia-oscillatory}. 
	Also, even under further conditions, when Sundman's series gives the positions of the bodies at all times, it can converge too slowly to approximate them accurately with a practical number of terms~\cite{oscar-prize,sundman,belorizky}. 
	
	These results leave open whether another method could approximate three-body motion efficiently in general. Specifically, we focus on the formulation of Lagrange: Can we predict the pairwise distances between the bodies at a given time~\cite{lagrange}? Indeed, given rational initial conditions (positions, velocities, masses) and a prediction time before the first collision\footnote{At a collision, the Newtonian force is undefined and requires a separate rule.}, an algorithm can approximate these distances to within any error tolerance in finite time~\cite{graca-zhong-buescu}.
	Hence, Feynman was right that enough arithmetic suffices~\cite{feynman-lectures}, reducing the question to how {\em efficiently} can it be done.

	In theoretical computer science, the standard criterion of efficiency is whether the running time of an algorithm is polynomial in the input length, measured in bits~\cite{sipser,yao-gravity}. Asking if three-body motion can be predicted efficiently~\cite{moore,wolfram-gravity,wolfram-compiler,webb,vasiliev-pavlov,vasiliev-precision,average-gravity,breen} gives a modern formulation to a question that fascinated scientists since Newton, Euler, and Poincaré~\cite{newton-de-motu,euler-e348,poincare-methodes-ii}: how much calculation is required to predict the positions of the bodies?
	Despite centuries of research, this question remained open. 


	We show that the three-body problem is computationally hard: even approximating the distance between only two of the bodies at a single target time is as hard as any decision problem solvable using memory that grows polynomially in the input size (the number of bits needed to specify the initial conditions and prediction time as rational numbers). In other words, this prediction problem belongs to the class of \(\mathrm{PSPACE}\)-hard problems~\cite[Chap.~8]{sipser}. 
	
	The PSPACE hardness persists even for an extremely coarse estimate: a polynomial-time algorithm that approximates the distance between two of the bodies within a factor exponential in the input length would imply that every problem solvable with polynomial memory could also be solved in polynomial time, which is widely considered very unlikely~\cite{sipser,arora-barak-ph}. Under this widely believed assumption, our result precludes any closed formula for the distance between two bodies at the target time that can be evaluated to very coarse accuracy in polynomial time, whether it uses polynomials, exponentials, trigonometric functions, or other mathematical primitives.

	The result holds even for motion in the plane without collisions and even if the prediction time is a fixed constant. 
	A hardness result for a restricted setting also implies hardness for the general problem. 
	The proof is based on the implementation of logical operations through mutual gravitational deflections~\cite{fredkin,svozil-gravity} of two bodies orbiting a heavier third body (see Technical overview). The proof was found using AI, and the result has been formally verified in Lean~\cite{lean}.

\subsection*{The computational hardness of the three-body problem}
	\addcontentsline{toc}{section}{The Computational Hardness of the Three-Body Problem}
	

	
	\paragraph{Notations.} Let $\Q_{>0}$ and $\R_{>0}$ denote the set of positive rationals and positive reals, respectively, and let $\|\cdot\|_2$ denote the Euclidean norm in the plane.
	For a twice differentiable trajectory $x$, one dot denotes velocity, $\dot x(t)=\frac{d}{dt}x(t)$, and two dots denote acceleration, $\ddot x(t)=\frac{d^2}{dt^2}x(t)$.

    We formalize the three-body problem under Newtonian gravity~\cite{newton} as follows.
    \begin{definition}\label{def:body}
		An instance of the \emph{three-body problem} is a tuple $I=\bigl((m_i,x_i^0,v_i^0)_{i=1}^{3},t_\ast\bigr)$. For $i\in\{1,2,3\}$, body $i$ has mass $m_i\in\Q_{>0}$, initial position $x_i^0\in\Q^2$ and initial velocity $v_i^0\in\Q^2$. The target time is $t_\ast\in\Q_{>0}$. Write $|I|$ for the number of bits in the binary encoding of the tuple $I$. The instance is \emph{promised} if there exist twice continuously differentiable position functions $x_1,x_2,x_3:[0,t_\ast]\to\R^2$ with $\|x_i(t)-x_j(t)\|_2>0$ for all $1\le i<j\le3$ and $0\le t\le t_\ast$, satisfying the following equations for each $i\in\{1,2,3\}$. 
		The following three lines specify the initial position, initial velocity, and acceleration, with the gravitational constant set to $1$.
		\begin{equation}\label{eq:motion}
			\begin{aligned}
				x_i(0)&=x_i^0,\\
				\dot x_i(0)&=v_i^0,\\
				\ddot x_i(t)&=\sum_{\substack{1\le j\le3\\j\ne i}}m_j
				\frac{x_j(t)-x_i(t)}{\|x_j(t)-x_i(t)\|_2^3}\quad(0\le t\le t_\ast).
			\end{aligned}
		\end{equation}
		The acceleration in~\eqref{eq:motion} is smooth away from collisions, so the given masses, initial positions and initial velocities uniquely determine these trajectories on $[0,t_\ast]$.
		For a real $\rho\ge1$, a rational number $y$ is a \emph{$\rho$-approximation} to the distance $\left\lVert x_1(t_\ast)-x_2(t_\ast)\right\rVert_2$ between Bodies 1 and 2 if and only if
		\begin{equation}\label{eq:approx}
			\left\lVert x_1(t_\ast)-x_2(t_\ast)\right\rVert_2/\rho\le y\le \rho\,\left\lVert x_1(t_\ast)-x_2(t_\ast)\right\rVert_2.
		\end{equation}
	\end{definition}
	
	We write $\mathrm P$, $\mathrm{NP}$ and $\mathrm{PSPACE}$ for the classes of decision problems defined by deterministic polynomial time, nondeterministic polynomial time and deterministic polynomial space, respectively (see Methods). Our main result is the following.
	
	\Needspace{6\baselineskip}
	\begin{theorem}\label{th:main}
The following problem is $\mathrm{PSPACE}$-\textnormal{hard}. Given a promised three-body instance \mbox{$I=\bigl((m_i,x_i^0,v_i^0)_{i=1}^{3},t_\ast\bigr)$}, output a $2^{|I|^{1/5}}$-approximation to $\left\lVert x_1(t_\ast)-x_2(t_\ast)\right\rVert_2$.
	\end{theorem}
	
	\subsection*{Implications}
	The proof shows how three bodies interacting solely through Newtonian gravity can solve arbitrary quantified Boolean formulas, with the computation encoded entirely in their initial conditions (see Technical Overview). 
	The result also holds for inputs encoded as standard scientific notation: $M2^e$ or $M10^e$ with $M,e\in\mathbb Z$, counting all bits of the mantissa $M$ and exponent $e$ in the encoding size of the instance $|I|$. Also, note that the reduction uses one prediction time and the hardness is preserved even if the prediction time is a fixed constant (see Supplementary Information, Corollary~\ref{cor:physical-scales}). 
    
    In particular, the result shows it is $\mathrm{PSPACE}$-hard to distinguish
 $
	\left\lVert x_1(t_\ast)-x_2(t_\ast)\right\rVert_2<2^{-|I|^{1/5}}$ from $
	\left\lVert x_1(t_\ast)-x_2(t_\ast)\right\rVert_2>2^{|I|^{1/5}}.
	$ 
	A polynomial-time algorithm deciding between these cases would imply $\mathrm P=\mathrm{NP}=\mathrm{PSPACE}$, widely believed
	not to hold. In fact, the prevailing conjecture is that $\mathrm P\subsetneq\mathrm{NP}\subsetneq\mathrm{PSPACE}$~\cite{arora-barak-ph}, which places the three-body problem as stated above outside $\mathrm{NP}$. Therefore, not only is the three-body problem unlikely to be solved efficiently, but even providing a short proof of which of the two cases holds, whose correctness can be verified efficiently, is believed to be impossible in general.

    We also show the result holds for average-case complexity, so there is a distribution of hard three-body instances from which one can efficiently sample instances 
	(see Supplementary Information, Corollary~\ref{cor:average}).

	\subsection*{Technical overview}\label{sec:encounter}
	
	The proof is based on showing that the three-body problem is as hard as any problem in PSPACE. Specifically, we start from a problem known to be hard, called TQBF~\cite{sipser} (see Methods), and efficiently transform any TQBF instance, a quantified Boolean formula, to a three-body instance (masses, velocities, positions) and a target time. At the target time, every approximation to the distance between bodies~1 and~2 within the factor stated in Theorem~\ref{th:main} is above $1$ if the formula is true and below $1$ if it is false. Therefore, an algorithm approximating the distance between the bodies also solves the Boolean formula, showing that the three-body problem is also PSPACE-hard.   
	
\begin{figure}[H]
		\centering
		\definecolor{bodyone}{HTML}{AA761A}
		\definecolor{bodytwo}{HTML}{BD514C}
		\definecolor{bodythree}{HTML}{604978}
		\definecolor{guide}{HTML}{6D7E88}
		\definecolor{eclipseSphereGold}{HTML}{E9A32D}
		\definecolor{eclipseSphereRed}{HTML}{E55750}
		\definecolor{eclipseSpherePurple}{HTML}{9C7AD8}
		\definecolor{eclipsePlanetGoldDark}{HTML}{8A5A12}
		\definecolor{eclipsePlanetGoldPale}{HTML}{FBE6B4}
		\definecolor{eclipsePlanetRedDark}{HTML}{7E231F}
		\definecolor{eclipsePlanetPurpleDark}{HTML}{4B2E83}
		\definecolor{eclipsePlanetPurplePale}{HTML}{DCCBF6}
		\newcommand{\eclipsePlanet}[3]{%
			\path #1 coordinate (eclipsePlanetCentre);
			\begin{scope}[shift={(eclipsePlanetCentre)}]
				\paintBodySurface{#2}{#3}%
			\end{scope}}
		\newcommand{\eclipseTracks}{%
			\draw[bodytwo,line width=1pt] (-1.65,0) ellipse[x radius=2.65cm,y radius=2.07364cm];
			\draw[bodyone,line width=1pt] (-1.30,0) ellipse[x radius=1.96cm,y radius=1.46683cm];
			\draw[bodyone,line width=.95pt,-{Stealth[length=4.5pt]}]
			plot[domain=-55:-35,samples=12] ({-1.30+1.96*cos(\x)},{1.46683*sin(\x)});
			\draw[bodytwo,line width=.95pt,-{Stealth[length=4.5pt]}]
			plot[domain=55:35,samples=12] ({-1.65+2.65*cos(\x)},{2.07364*sin(\x)}); }
		\newcommand{\eclipseFocus}{%
			\eclipsePlanet{(0,0)}{eclipseSpherePurple}{5.41}
			\path (0,0) node[below left,text=bodythree,inner sep=4.15pt] {$x_3$}; }
		\newsavebox{\eclipsePoster}
		\sbox{\eclipsePoster}{%
			\begin{tikzpicture}[x=1cm,y=1cm,font=\small,line cap=round,line join=round]
				\eclipseTracks
				\draw[guide,dashed,-{Stealth[length=4pt]}] (0,0)--(2.18,0);
				\foreach \x in {.66,1.00} \draw[guide!75,line width=.4pt] (\x,-.08)--(\x,-.61);
				\draw[guide,line width=.55pt] (.66,-.56)--(1.00,-.56);
				\draw[guide,line width=.5pt] (.83,-.56)--(1.15,-.86)--(1.46,-.86)
				node[right,text=black,inner sep=2pt] {$\lVert x_2-x_1\rVert_2$};
				\eclipseFocus
				\draw[bodyone!75,line width=.45pt] (.61,.06)--(.40,.34)--(.25,.34)
				node[left,text=bodyone,inner sep=2pt] {$x_1$};
				\draw[bodytwo!75,line width=.45pt] (1.06,.06)--(1.28,.34)--(1.44,.34)
				node[right,text=bodytwo,inner sep=2pt] {$x_2$};
				\eclipsePlanet{(.66,0)}{eclipseSphereGold}{3.12}
				\eclipsePlanet{(1,0)}{eclipseSphereRed}{3.64}
				\pgfpointanchor{current bounding box}{south west}\pgfgetlastxy{\ex}{\ey}%
				\xdef\eclipseSW{(\the\dimexpr\ex-6pt\relax,\the\dimexpr\ey-6pt\relax)}%
				\pgfpointanchor{current bounding box}{north east}\pgfgetlastxy{\ex}{\ey}%
				\xdef\eclipseNE{(\the\dimexpr\ex+6pt\relax,\the\dimexpr\ey+6pt\relax)}%
		\end{tikzpicture}}
		\newcount\eclipseK
		\newcommand{\eclipseSample}[7]{%
			\expandafter\def\csname eclipseOne#1\endcsname{#2}%
			\expandafter\def\csname eclipseTwo#1\endcsname{#3}%
			\expandafter\def\csname eclipseThree#1\endcsname{#4}%
			\expandafter\def\csname eclipseFrame#1\endcsname{\eclipseDraw{#1}{#5}{#6}{#7}}}
		\newcommand{\eclipseStroke}[4]{%
			\ifnum#2<#3\relax
			\edef\eclipsePath{\csname eclipse#1#2\endcsname}%
			\eclipseK=#2\relax
			\loop\ifnum\eclipseK<#3\relax
			\advance\eclipseK by 1\relax
			\edef\eclipsePath{\eclipsePath--\csname eclipse#1\the\eclipseK\endcsname}%
			\repeat
			\draw[#4] \eclipsePath;
			\fi}
		\newcommand{\eclipseDraw}[4]{%
			\begin{tikzpicture}[x=1cm,y=1cm,font=\small,line cap=round,line join=round]
				\path[use as bounding box] \eclipseSW rectangle \eclipseNE;
				\begin{pgfinterruptboundingbox}
					\clip \eclipseSW rectangle \eclipseNE;
					\fill[white] \eclipseSW rectangle \eclipseNE;
					\begin{scope}[#4]
						\ifnum#1>320\relax
						\pgfmathsetmacro{\eclipseOpacity}{(#1-320)/22}%
						\begin{scope}[opacity=\eclipseOpacity]\eclipseTracks\end{scope}
						\fi
						\pgfmathsetmacro{\eclipseInk}{min(1,(342-#1)/20)}%
						\begin{scope}[opacity=\eclipseInk]
							\foreach \body/\ink in {One/bodyone,Two/bodytwo,Three/bodythree}{%
								\eclipseStroke{\body}{#2}{#3}{\ink!52,line width=.72pt}%
								\eclipseStroke{\body}{#3}{#1}{\ink,line width=1.03pt}}
						\end{scope}
						\edef\eclipseA{\csname eclipseOne#1\endcsname}%
						\edef\eclipseB{\csname eclipseTwo#1\endcsname}%
						\edef\eclipseC{\csname eclipseThree#1\endcsname}%
						\def\eclipseSight##1{\draw[guide,dashed,-{Stealth[length=4pt]},shorten >=-6pt]
							\eclipseC--##1;}%
						\ifnum#1>64 \ifnum#1<72 \eclipseSight\eclipseB\fi\fi
						\ifnum#1>90 \ifnum#1<95 \eclipseSight\eclipseA\fi\fi
						\ifnum#1>171 \ifnum#1<179 \eclipseSight\eclipseB\fi\fi
						\eclipsePlanet{\eclipseC}{eclipseSpherePurple}{5.41}
						\eclipsePlanet{\eclipseA}{eclipseSphereGold}{3.12}
						\eclipsePlanet{\eclipseB}{eclipseSphereRed}{3.64}
						\ifnum#1<18\relax
						\node[above left,text=bodyone] at \eclipseA {$x_1$};
						\node[above right,text=bodytwo] at \eclipseB {$x_2$};
						\node[below left,text=bodythree,inner sep=4.15pt] at \eclipseC {$x_3$};
						\fi
					\end{scope}
				\end{pgfinterruptboundingbox}
		\end{tikzpicture}}
		\eclipseSample{0}{(-0.82928,0.07663)}{(0.94813,0.69996)}{(0.23636,-0.18649)}{0}{0}{shift={(-0.62,-1.02)},scale=2}%
		\eclipseSample{1}{(-0.82928,0.07663)}{(0.94813,0.69996)}{(0.23636,-0.18649)}{0}{0}{shift={(-0.62,-1.02)},scale=2}%
		\eclipseSample{2}{(-0.82928,0.07663)}{(0.94813,0.69996)}{(0.23636,-0.18649)}{0}{0}{shift={(-0.62,-1.02)},scale=2}%
		\eclipseSample{3}{(-0.82928,0.07663)}{(0.94813,0.69996)}{(0.23636,-0.18649)}{0}{0}{shift={(-0.62,-1.02)},scale=2}%
		\eclipseSample{4}{(-0.82928,0.07663)}{(0.94813,0.69996)}{(0.23636,-0.18649)}{0}{0}{shift={(-0.62,-1.02)},scale=2}%
		\eclipseSample{5}{(-0.82928,0.07663)}{(0.94813,0.69996)}{(0.23636,-0.18649)}{0}{0}{shift={(-0.62,-1.02)},scale=2}%
		\eclipseSample{6}{(-0.82928,0.07663)}{(0.94813,0.69996)}{(0.23636,-0.18649)}{0}{0}{shift={(-0.62,-1.02)},scale=2}%
		\eclipseSample{7}{(-0.82928,0.07663)}{(0.94813,0.69996)}{(0.23636,-0.18649)}{0}{0}{shift={(-0.62,-1.02)},scale=2}%
		\eclipseSample{8}{(-0.82928,0.07663)}{(0.94813,0.69996)}{(0.23636,-0.18649)}{0}{0}{shift={(-0.62,-1.02)},scale=2}%
		\eclipseSample{9}{(-0.82928,0.07663)}{(0.94813,0.69996)}{(0.23636,-0.18649)}{0}{0}{shift={(-0.62,-1.02)},scale=2}%
		\eclipseSample{10}{(-0.82928,0.07663)}{(0.94813,0.69996)}{(0.23636,-0.18649)}{0}{0}{shift={(-0.62,-1.02)},scale=2}%
		\eclipseSample{11}{(-0.82928,0.07663)}{(0.94813,0.69996)}{(0.23636,-0.18649)}{0}{0}{shift={(-0.62,-1.02)},scale=2}%
		\eclipseSample{12}{(-0.82928,0.07663)}{(0.94813,0.69996)}{(0.23636,-0.18649)}{0}{0}{shift={(-0.62,-1.02)},scale=2}%
		\eclipseSample{13}{(-0.82928,0.07663)}{(0.94813,0.69996)}{(0.23636,-0.18649)}{0}{0}{shift={(-0.62,-1.02)},scale=2}%
		\eclipseSample{14}{(-0.82928,0.07663)}{(0.94813,0.69996)}{(0.23636,-0.18649)}{0}{0}{shift={(-0.62,-1.02)},scale=2}%
		\eclipseSample{15}{(-0.82928,0.07663)}{(0.94813,0.69996)}{(0.23636,-0.18649)}{0}{0}{shift={(-0.62,-1.02)},scale=2}%
		\eclipseSample{16}{(-0.82928,0.07663)}{(0.94813,0.69996)}{(0.23636,-0.18649)}{0}{0}{shift={(-0.62,-1.02)},scale=2}%
		\eclipseSample{17}{(-0.82928,0.07663)}{(0.94813,0.69996)}{(0.23636,-0.18649)}{0}{0}{shift={(-0.62,-1.02)},scale=2}%
		\eclipseSample{18}{(-0.80668,0.12479)}{(0.96589,0.72845)}{(0.22853,-0.20083)}{0}{0}{shift={(-0.62,-1.02)},scale=2}%
		\eclipseSample{19}{(-0.78164,0.17231)}{(0.9823,0.75535)}{(0.22067,-0.21468)}{0}{0}{shift={(-0.62,-1.02)},scale=2}%
		\eclipseSample{20}{(-0.75416,0.21901)}{(0.99746,0.78077)}{(0.21276,-0.22804)}{0}{0}{shift={(-0.62,-1.02)},scale=2}%
		\eclipseSample{21}{(-0.72425,0.26475)}{(1.01146,0.8048)}{(0.20477,-0.24091)}{0}{0}{shift={(-0.62,-1.02)},scale=2}%
		\eclipseSample{22}{(-0.69195,0.30937)}{(1.02435,0.82752)}{(0.1967,-0.25329)}{0}{0}{shift={(-0.62,-1.02)},scale=2}%
		\eclipseSample{23}{(-0.65731,0.35269)}{(1.03621,0.84902)}{(0.18854,-0.26516)}{0}{0}{shift={(-0.62,-1.02)},scale=2}%
		\eclipseSample{24}{(-0.62041,0.39458)}{(1.04708,0.86934)}{(0.18029,-0.27652)}{0}{0}{shift={(-0.62,-1.02)},scale=2}%
		\eclipseSample{25}{(-0.58133,0.4349)}{(1.05699,0.88855)}{(0.17195,-0.28737)}{0}{0}{shift={(-0.62,-1.02)},scale=2}%
		\eclipseSample{26}{(-0.54018,0.47351)}{(1.066,0.90669)}{(0.16353,-0.2977)}{0}{0}{shift={(-0.62,-1.02)},scale=2}%
		\eclipseSample{27}{(-0.49705,0.51029)}{(1.07411,0.9238)}{(0.15503,-0.30749)}{0}{0}{shift={(-0.62,-1.02)},scale=2}%
		\eclipseSample{28}{(-0.45208,0.54516)}{(1.08137,0.93993)}{(0.14647,-0.31676)}{0}{0}{shift={(-0.62,-1.02)},scale=2}%
		\eclipseSample{29}{(-0.4054,0.57801)}{(1.08779,0.9551)}{(0.13786,-0.32548)}{0}{0}{shift={(-0.62,-1.02)},scale=2}%
		\eclipseSample{30}{(-0.35715,0.60879)}{(1.09339,0.96935)}{(0.12923,-0.33366)}{0}{0}{shift={(-0.62,-1.02)},scale=2}%
		\eclipseSample{31}{(-0.30745,0.63744)}{(1.09817,0.98271)}{(0.12058,-0.34129)}{0}{0}{shift={(-0.62,-1.02)},scale=2}%
		\eclipseSample{32}{(-0.25645,0.66393)}{(1.10214,0.99518)}{(0.11193,-0.34839)}{0}{0}{shift={(-0.62,-1.02)},scale=2}%
		\eclipseSample{33}{(-0.20428,0.68826)}{(1.10532,1.0068)}{(0.10331,-0.35494)}{0}{0}{shift={(-0.62,-1.02)},scale=2}%
		\eclipseSample{34}{(-0.15108,0.71041)}{(1.10769,1.01758)}{(0.09474,-0.36096)}{0}{0}{shift={(-0.62,-1.02)},scale=2}%
		\eclipseSample{35}{(-0.09695,0.73042)}{(1.10925,1.02753)}{(0.08623,-0.36645)}{0}{0}{shift={(-0.62,-1.02)},scale=2}%
		\eclipseSample{36}{(-0.04201,0.74831)}{(1.11,1.03667)}{(0.0778,-0.37141)}{0}{18}{shift={(-0.62,-1.02)},scale=2}%
		\eclipseSample{37}{(0.01364,0.76413)}{(1.10992,1.04499)}{(0.06947,-0.37587)}{0}{19}{shift={(-0.62,-1.02)},scale=2}%
		\eclipseSample{38}{(0.06993,0.77796)}{(1.109,1.05251)}{(0.06126,-0.37982)}{0}{20}{shift={(-0.62,-1.02)},scale=2}%
		\eclipseSample{39}{(0.12679,0.78986)}{(1.1072,1.05922)}{(0.05318,-0.38328)}{0}{21}{shift={(-0.62,-1.02)},scale=2}%
		\eclipseSample{40}{(0.18417,0.79992)}{(1.10449,1.06512)}{(0.04525,-0.38627)}{0}{22}{shift={(-0.62,-1.02)},scale=2}%
		\eclipseSample{41}{(0.24206,0.80826)}{(1.10084,1.0702)}{(0.03748,-0.38879)}{0}{23}{shift={(-0.62,-1.02)},scale=2}%
		\eclipseSample{42}{(0.30045,0.81499)}{(1.09618,1.07443)}{(0.02989,-0.39085)}{0}{24}{shift={(-0.62,-1.02)},scale=2}%
		\eclipseSample{43}{(0.32227,0.8171)}{(1.09418,1.07578)}{(0.02711,-0.39151)}{0}{24}{shift={(-0.62,-1.02)},scale=2}%
		\eclipseSample{44}{(0.34415,0.81902)}{(1.09204,1.07701)}{(0.02437,-0.3921)}{0}{24}{shift={(-0.62,-1.02)},scale=2}%
		\eclipseSample{45}{(0.36613,0.82075)}{(1.08974,1.07811)}{(0.02165,-0.39264)}{0}{25}{shift={(-0.62,-1.02)},scale=2}%
		\eclipseSample{46}{(0.38819,0.82231)}{(1.08727,1.07909)}{(0.01895,-0.39312)}{0}{25}{shift={(-0.62,-1.02)},scale=2}%
		\eclipseSample{47}{(0.41034,0.8237)}{(1.08464,1.07993)}{(0.01629,-0.39354)}{0}{25}{shift={(-0.62,-1.02)},scale=2}%
		\eclipseSample{48}{(0.43259,0.82493)}{(1.08184,1.08065)}{(0.01365,-0.3939)}{0}{26}{shift={(-0.62,-1.02)},scale=2}%
		\eclipseSample{49}{(0.45495,0.82601)}{(1.07887,1.08123)}{(0.01104,-0.39421)}{0}{26}{shift={(-0.62,-1.02)},scale=2}%
		\eclipseSample{50}{(0.47743,0.82696)}{(1.0757,1.08166)}{(0.00846,-0.39446)}{0}{27}{shift={(-0.62,-1.02)},scale=2}%
		\eclipseSample{51}{(0.50004,0.82779)}{(1.07235,1.08195)}{(0.00591,-0.39466)}{0}{27}{shift={(-0.62,-1.02)},scale=2}%
		\eclipseSample{52}{(0.52279,0.82851)}{(1.06879,1.08208)}{(0.00338,-0.3948)}{0}{27}{shift={(-0.62,-1.02)},scale=2}%
		\eclipseSample{53}{(0.5457,0.82915)}{(1.06502,1.08206)}{(0.00089,-0.39489)}{0}{28}{shift={(-0.62,-1.02)},scale=2}%
		\eclipseSample{54}{(0.56877,0.82971)}{(1.06102,1.08186)}{(-0.00157,-0.39492)}{0}{28}{shift={(-0.62,-1.02)},scale=2}%
		\eclipseSample{55}{(0.59204,0.83023)}{(1.0568,1.08148)}{(-0.004,-0.39491)}{0}{28}{shift={(-0.62,-1.02)},scale=2}%
		\eclipseSample{56}{(0.61552,0.83073)}{(1.05232,1.08091)}{(-0.00641,-0.39484)}{0}{29}{shift={(-0.62,-1.02)},scale=2}%
		\eclipseSample{57}{(0.63924,0.83123)}{(1.04757,1.08014)}{(-0.00878,-0.39472)}{0}{29}{shift={(-0.62,-1.02)},scale=2}%
		\eclipseSample{58}{(0.66322,0.83178)}{(1.04255,1.07913)}{(-0.01112,-0.39455)}{0}{29}{shift={(-0.62,-1.02)},scale=2}%
		\eclipseSample{59}{(0.6875,0.83241)}{(1.03722,1.07788)}{(-0.01343,-0.39433)}{0}{30}{shift={(-0.62,-1.02)},scale=2}%
		\eclipseSample{60}{(0.71211,0.83318)}{(1.03156,1.07635)}{(-0.01571,-0.39406)}{0}{30}{shift={(-0.62,-1.02)},scale=2}%
		\eclipseSample{61}{(0.73711,0.83415)}{(1.02555,1.07451)}{(-0.01795,-0.39375)}{0}{31}{shift={(-0.62,-1.02)},scale=2}%
		\eclipseSample{62}{(0.76253,0.83539)}{(1.01915,1.0723)}{(-0.02017,-0.39339)}{0}{31}{shift={(-0.62,-1.02)},scale=2}%
		\eclipseSample{63}{(0.78843,0.83703)}{(1.01235,1.06968)}{(-0.02235,-0.39297)}{0}{31}{shift={(-0.62,-1.02)},scale=2}%
		\eclipseSample{64}{(0.81487,0.83918)}{(1.00508,1.06656)}{(-0.0245,-0.39252)}{0}{32}{shift={(-0.62,-1.02)},scale=2}%
		\eclipseSample{65}{(0.84192,0.84203)}{(0.99733,1.06284)}{(-0.02662,-0.39201)}{0}{32}{shift={(-0.62,-1.02)},scale=2}%
		\eclipseSample{66}{(0.84192,0.84203)}{(0.99733,1.06284)}{(-0.02662,-0.39201)}{0}{32}{shift={(-0.62,-1.02)},scale=2}%
		\eclipseSample{67}{(0.84192,0.84203)}{(0.99733,1.06284)}{(-0.02662,-0.39201)}{0}{32}{shift={(-0.62,-1.02)},scale=2}%
		\eclipseSample{68}{(0.84192,0.84203)}{(0.99733,1.06284)}{(-0.02662,-0.39201)}{0}{32}{shift={(-0.62,-1.02)},scale=2}%
		\eclipseSample{69}{(0.84192,0.84203)}{(0.99733,1.06284)}{(-0.02662,-0.39201)}{0}{32}{shift={(-0.62,-1.02)},scale=2}%
		\eclipseSample{70}{(0.84192,0.84203)}{(0.99733,1.06284)}{(-0.02662,-0.39201)}{0}{32}{shift={(-0.62,-1.02)},scale=2}%
		\eclipseSample{71}{(0.84192,0.84203)}{(0.99733,1.06284)}{(-0.02662,-0.39201)}{0}{32}{shift={(-0.62,-1.02)},scale=2}%
		\eclipseSample{72}{(0.86216,0.8447)}{(0.99132,1.05964)}{(-0.02815,-0.39162)}{0}{32}{shift={(-0.62,-1.02)},scale=2}%
		\eclipseSample{73}{(0.88278,0.84801)}{(0.98502,1.05597)}{(-0.02967,-0.39119)}{0}{33}{shift={(-0.62,-1.02)},scale=2}%
		\eclipseSample{74}{(0.90376,0.85212)}{(0.97842,1.05172)}{(-0.03117,-0.39075)}{0}{33}{shift={(-0.62,-1.02)},scale=2}%
		\eclipseSample{75}{(0.92508,0.85722)}{(0.97155,1.04678)}{(-0.03265,-0.39028)}{0}{33}{shift={(-0.62,-1.02)},scale=2}%
		\eclipseSample{76}{(0.94667,0.86358)}{(0.96446,1.04099)}{(-0.03411,-0.38978)}{0}{33}{shift={(-0.62,-1.02)},scale=2}%
		\eclipseSample{77}{(0.96836,0.87149)}{(0.95723,1.03418)}{(-0.03556,-0.38927)}{0}{34}{shift={(-0.62,-1.02)},scale=2}%
		\eclipseSample{78}{(0.98985,0.88126)}{(0.95005,1.02615)}{(-0.03699,-0.38873)}{0}{34}{shift={(-0.62,-1.02)},scale=2}%
		\eclipseSample{79}{(1.01068,0.89317)}{(0.94321,1.01675)}{(-0.0384,-0.38816)}{0}{34}{shift={(-0.62,-1.02)},scale=2}%
		\eclipseSample{80}{(1.0302,0.90727)}{(0.93707,1.00594)}{(-0.0398,-0.38758)}{0}{35}{shift={(-0.62,-1.02)},scale=2}%
		\eclipseSample{81}{(1.04778,0.92333)}{(0.93204,0.99387)}{(-0.04118,-0.38697)}{0}{35}{shift={(-0.62,-1.02)},scale=2}%
		\eclipseSample{82}{(1.06294,0.94078)}{(0.92839,0.98086)}{(-0.04254,-0.38633)}{0}{35}{shift={(-0.62,-1.02)},scale=2}%
		\eclipseSample{83}{(1.07557,0.95894)}{(0.92618,0.96735)}{(-0.04388,-0.38568)}{0}{35}{shift={(-0.62,-1.02)},scale=2}%
		\eclipseSample{84}{(1.08588,0.97719)}{(0.92531,0.95368)}{(-0.04521,-0.385)}{0}{36}{shift={(-0.62,-1.02)},scale=2}%
		\eclipseSample{85}{(1.0942,0.99512)}{(0.92555,0.94012)}{(-0.04652,-0.3843)}{0}{36}{shift={(-0.62,-1.02)},scale=2}%
		\eclipseSample{86}{(1.10092,1.01251)}{(0.92668,0.92679)}{(-0.04781,-0.38357)}{0}{36}{shift={(-0.62,-1.02)},scale=2}%
		\eclipseSample{87}{(1.10637,1.02924)}{(0.92851,0.91376)}{(-0.04908,-0.38283)}{0}{36}{shift={(-0.62,-1.02)},scale=2}%
		\eclipseSample{88}{(1.11081,1.04531)}{(0.93087,0.90103)}{(-0.05034,-0.38206)}{0}{37}{shift={(-0.62,-1.02)},scale=2}%
		\eclipseSample{89}{(1.11445,1.06073)}{(0.93364,0.88861)}{(-0.05158,-0.38126)}{0}{37}{shift={(-0.62,-1.02)},scale=2}%
		\eclipseSample{90}{(1.11745,1.07553)}{(0.93672,0.87647)}{(-0.0528,-0.38045)}{0}{37}{shift={(-0.62,-1.02)},scale=2}%
		\eclipseSample{91}{(1.11994,1.08975)}{(0.94004,0.86458)}{(-0.054,-0.37961)}{0}{38}{shift={(-0.62,-1.02)},scale=2}%
		\eclipseSample{92}{(1.11994,1.08975)}{(0.94004,0.86458)}{(-0.054,-0.37961)}{0}{38}{shift={(-0.62,-1.02)},scale=2}%
		\eclipseSample{93}{(1.11994,1.08975)}{(0.94004,0.86458)}{(-0.054,-0.37961)}{0}{38}{shift={(-0.62,-1.02)},scale=2}%
		\eclipseSample{94}{(1.11994,1.08975)}{(0.94004,0.86458)}{(-0.054,-0.37961)}{0}{38}{shift={(-0.62,-1.02)},scale=2}%
		\eclipseSample{95}{(1.12265,1.10833)}{(0.94486,0.84871)}{(-0.05561,-0.37843)}{0}{38}{shift={(-0.62,-1.02)},scale=2}%
		\eclipseSample{96}{(1.12475,1.12602)}{(0.94991,0.8332)}{(-0.05719,-0.3772)}{0}{38}{shift={(-0.62,-1.02)},scale=2}%
		\eclipseSample{97}{(1.12636,1.14292)}{(0.95513,0.81799)}{(-0.05874,-0.37594)}{0}{39}{shift={(-0.62,-1.02)},scale=2}%
		\eclipseSample{98}{(1.12757,1.1591)}{(0.96044,0.80305)}{(-0.06024,-0.37463)}{0}{39}{shift={(-0.62,-1.02)},scale=2}%
		\eclipseSample{99}{(1.12845,1.17464)}{(0.96581,0.78832)}{(-0.06172,-0.37328)}{0}{39}{shift={(-0.62,-1.02)},scale=2}%
		\eclipseSample{100}{(1.12905,1.18959)}{(0.9712,0.77378)}{(-0.06316,-0.37188)}{0}{40}{shift={(-0.62,-1.02)},scale=2}%
		\eclipseSample{101}{(1.12942,1.20401)}{(0.97658,0.75939)}{(-0.06456,-0.37045)}{0}{40}{shift={(-0.62,-1.02)},scale=2}%
		\eclipseSample{102}{(1.12959,1.21794)}{(0.98194,0.74513)}{(-0.06592,-0.36897)}{0}{41}{shift={(-0.62,-1.02)},scale=2}%
		\eclipseSample{103}{(1.12958,1.23141)}{(0.98726,0.73098)}{(-0.06725,-0.36746)}{0}{41}{shift={(-0.62,-1.02)},scale=2}%
		\eclipseSample{104}{(1.12942,1.24447)}{(0.99252,0.7169)}{(-0.06854,-0.3659)}{0}{41}{shift={(-0.62,-1.02)},scale=2}%
		\eclipseSample{105}{(1.12912,1.25714)}{(0.99771,0.7029)}{(-0.0698,-0.3643)}{0}{42}{shift={(-0.62,-1.02)},scale=2}%
		\eclipseSample{106}{(1.1287,1.26944)}{(1.00283,0.68895)}{(-0.07101,-0.36265)}{0}{42}{shift={(-0.62,-1.02)},scale=2}%
		\eclipseSample{107}{(1.12816,1.28139)}{(1.00786,0.67505)}{(-0.07219,-0.36097)}{0}{42}{shift={(-0.62,-1.02)},scale=2}%
		\eclipseSample{108}{(1.12751,1.29303)}{(1.01279,0.66117)}{(-0.07332,-0.35925)}{0}{43}{shift={(-0.62,-1.02)},scale=2}%
		\eclipseSample{109}{(1.12677,1.30436)}{(1.01762,0.64731)}{(-0.07442,-0.35748)}{0}{44}{shift={(-0.62,-1.02)},scale=2}%
		\eclipseSample{110}{(1.12595,1.3154)}{(1.02235,0.63346)}{(-0.07548,-0.35568)}{0}{45}{shift={(-0.62,-1.02)},scale=2}%
		\eclipseSample{111}{(1.12503,1.32617)}{(1.02696,0.61961)}{(-0.07649,-0.35383)}{0}{46}{shift={(-0.62,-1.02)},scale=2}%
		\eclipseSample{112}{(1.12404,1.33668)}{(1.03145,0.60576)}{(-0.07747,-0.35194)}{0}{47}{shift={(-0.62,-1.01992)},scale=1.99992}%
		\eclipseSample{113}{(1.12298,1.34694)}{(1.03582,0.5919)}{(-0.0784,-0.35002)}{0}{48}{shift={(-0.62,-1.01938)},scale=1.99943}%
		\eclipseSample{114}{(1.12184,1.35696)}{(1.04007,0.57802)}{(-0.07929,-0.34805)}{18}{49}{shift={(-0.62,-1.01834)},scale=1.99849}%
		\eclipseSample{115}{(1.12064,1.36676)}{(1.04418,0.56412)}{(-0.08014,-0.34604)}{18}{50}{shift={(-0.62,-1.01682)},scale=1.9971}%
		\eclipseSample{116}{(1.11372,1.41249)}{(1.06263,0.49426)}{(-0.08372,-0.33544)}{20}{55}{shift={(-0.62,-1.00249)},scale=1.98403}%
		\eclipseSample{117}{(1.10543,1.45362)}{(1.0773,0.42332)}{(-0.08614,-0.32387)}{22}{60}{shift={(-0.62,-0.97805)},scale=1.96173}%
		\eclipseSample{118}{(1.0959,1.49073)}{(1.08779,0.35103)}{(-0.08733,-0.31137)}{23}{65}{shift={(-0.62,-0.94506)},scale=1.93163}%
		\eclipseSample{119}{(1.08523,1.52428)}{(1.0937,0.27726)}{(-0.08721,-0.29796)}{25}{78}{shift={(-0.62,-0.90508)},scale=1.89516}%
		\eclipseSample{120}{(1.07347,1.55456)}{(1.09461,0.202)}{(-0.08567,-0.28368)}{27}{85}{shift={(-0.62,-0.8597)},scale=1.85376}%
		\eclipseSample{121}{(1.06064,1.58181)}{(1.09007,0.12529)}{(-0.08261,-0.26859)}{29}{91}{shift={(-0.62,-0.81046)},scale=1.80884}%
		\eclipseSample{122}{(1.04677,1.6062)}{(1.07957,0.04727)}{(-0.07791,-0.25275)}{31}{99}{shift={(-0.62,-0.75894)},scale=1.76184}%
		\eclipseSample{123}{(1.03187,1.62787)}{(1.06257,-0.03183)}{(-0.07142,-0.23622)}{33}{104}{shift={(-0.62,-0.7067)},scale=1.71419}%
		\eclipseSample{124}{(1.01594,1.64692)}{(1.03845,-0.11167)}{(-0.063,-0.21912)}{35}{109}{shift={(-0.62,-0.65531)},scale=1.6673}%
		\eclipseSample{125}{(0.999,1.6634)}{(1.00653,-0.1918)}{(-0.05248,-0.20156)}{36}{114}{shift={(-0.62,-0.60634)},scale=1.62263}%
		\eclipseSample{126}{(0.98103,1.67736)}{(0.96607,-0.27157)}{(-0.03967,-0.18371)}{38}{116}{shift={(-0.62,-0.56135)},scale=1.58158}%
		\eclipseSample{127}{(0.96203,1.68883)}{(0.91624,-0.35012)}{(-0.02436,-0.16579)}{40}{117}{shift={(-0.62,-0.5219)},scale=1.54559}%
		\eclipseSample{128}{(0.942,1.6978)}{(0.85618,-0.42629)}{(-0.00635,-0.1481)}{42}{118}{shift={(-0.62,-0.48956)},scale=1.51609}%
		\eclipseSample{129}{(0.92093,1.70427)}{(0.78505,-0.49851)}{(0.0146,-0.13101)}{46}{119}{shift={(-0.62,-0.4659)},scale=1.49451}%
		\eclipseSample{130}{(0.89882,1.70819)}{(0.70209,-0.56473)}{(0.03866,-0.11505)}{51}{120}{shift={(-0.62,-0.45249)},scale=1.48227}%
		\eclipseSample{131}{(0.87566,1.70952)}{(0.60686,-0.62225)}{(0.06594,-0.10087)}{56}{121}{shift={(-0.62,-0.45)},scale=1.48}%
		\eclipseSample{132}{(0.85146,1.70819)}{(0.49952,-0.66767)}{(0.0964,-0.08931)}{61}{122}{shift={(-0.62,-0.45)},scale=1.48}%
		\eclipseSample{133}{(0.82622,1.70413)}{(0.38134,-0.69701)}{(0.12973,-0.08137)}{72}{123}{shift={(-0.62,-0.45)},scale=1.48}%
		\eclipseSample{134}{(0.79997,1.69724)}{(0.25518,-0.70613)}{(0.16521,-0.07805)}{79}{124}{shift={(-0.62,-0.45)},scale=1.48}%
		\eclipseSample{135}{(0.77272,1.68743)}{(0.12583,-0.69163)}{(0.20163,-0.08021)}{86}{125}{shift={(-0.62,-0.45)},scale=1.48}%
		\eclipseSample{136}{(0.74451,1.67459)}{(-0.00031,-0.6521)}{(0.2374,-0.08816)}{95}{126}{shift={(-0.62,-0.45)},scale=1.48}%
		\eclipseSample{137}{(0.71539,1.65864)}{(-0.11656,-0.58901)}{(0.27083,-0.10154)}{100}{127}{shift={(-0.62,-0.45)},scale=1.48}%
		\eclipseSample{138}{(0.68542,1.63948)}{(-0.21757,-0.50646)}{(0.30058,-0.11931)}{105}{128}{shift={(-0.62,-0.45)},scale=1.48}%
		\eclipseSample{139}{(0.65465,1.61703)}{(-0.30033,-0.40995)}{(0.32589,-0.14007)}{110}{129}{shift={(-0.62,-0.45)},scale=1.48}%
		\eclipseSample{140}{(0.62311,1.5912)}{(-0.36418,-0.30493)}{(0.34658,-0.16245)}{115}{130}{shift={(-0.62,-0.45)},scale=1.48}%
		\eclipseSample{141}{(0.59087,1.5619)}{(-0.41007,-0.19595)}{(0.36289,-0.1853)}{116}{131}{shift={(-0.62,-0.45)},scale=1.48}%
		\eclipseSample{142}{(0.55793,1.52903)}{(-0.43978,-0.08636)}{(0.37526,-0.20776)}{117}{132}{shift={(-0.62,-0.45)},scale=1.48}%
		\eclipseSample{143}{(0.52431,1.49246)}{(-0.45532,0.02156)}{(0.38418,-0.22926)}{118}{133}{shift={(-0.62,-0.45)},scale=1.48}%
		\eclipseSample{144}{(0.49001,1.45206)}{(-0.45862,0.12634)}{(0.39015,-0.24939)}{119}{134}{shift={(-0.62,-0.45)},scale=1.48}%
		\eclipseSample{145}{(0.45498,1.40762)}{(-0.45142,0.2271)}{(0.39361,-0.26792)}{120}{135}{shift={(-0.62,-0.45)},scale=1.48}%
		\eclipseSample{146}{(0.41917,1.35892)}{(-0.43519,0.32334)}{(0.39492,-0.28467)}{121}{136}{shift={(-0.62,-0.45)},scale=1.48}%
		\eclipseSample{147}{(0.38245,1.30564)}{(-0.41112,0.41486)}{(0.39441,-0.29956)}{122}{137}{shift={(-0.62,-0.45)},scale=1.48}%
		\eclipseSample{148}{(0.34463,1.24737)}{(-0.38018,0.50167)}{(0.39235,-0.31252)}{123}{138}{shift={(-0.62,-0.45)},scale=1.48}%
		\eclipseSample{149}{(0.33514,1.23225)}{(-0.37162,0.52228)}{(0.39163,-0.31541)}{124}{139}{shift={(-0.62,-0.45)},scale=1.48}%
		\eclipseSample{150}{(0.32556,1.21678)}{(-0.36269,0.54262)}{(0.39084,-0.31817)}{124}{139}{shift={(-0.62,-0.45)},scale=1.48}%
		\eclipseSample{151}{(0.31588,1.20095)}{(-0.35341,0.56269)}{(0.38997,-0.32082)}{124}{139}{shift={(-0.62,-0.45)},scale=1.48}%
		\eclipseSample{152}{(0.30609,1.18476)}{(-0.34377,0.5825)}{(0.38903,-0.32334)}{124}{139}{shift={(-0.62,-0.45)},scale=1.48}%
		\eclipseSample{153}{(0.29617,1.1682)}{(-0.33379,0.60205)}{(0.38802,-0.32574)}{125}{140}{shift={(-0.62,-0.45)},scale=1.48}%
		\eclipseSample{154}{(0.28612,1.15124)}{(-0.32346,0.62136)}{(0.38695,-0.32802)}{125}{140}{shift={(-0.62,-0.45)},scale=1.48}%
		\eclipseSample{155}{(0.27593,1.13387)}{(-0.31278,0.64042)}{(0.38581,-0.33019)}{125}{140}{shift={(-0.62,-0.45)},scale=1.48}%
		\eclipseSample{156}{(0.26556,1.11608)}{(-0.30175,0.65925)}{(0.3846,-0.33222)}{125}{140}{shift={(-0.62,-0.45)},scale=1.48}%
		\eclipseSample{157}{(0.25501,1.09785)}{(-0.29037,0.67785)}{(0.38334,-0.33414)}{126}{140}{shift={(-0.62,-0.45)},scale=1.48}%
		\eclipseSample{158}{(0.24423,1.07915)}{(-0.27863,0.69624)}{(0.38202,-0.33593)}{126}{141}{shift={(-0.62,-0.45)},scale=1.48}%
		\eclipseSample{159}{(0.23321,1.05997)}{(-0.26652,0.71443)}{(0.38065,-0.3376)}{126}{141}{shift={(-0.62,-0.45)},scale=1.48}%
		\eclipseSample{160}{(0.2219,1.04027)}{(-0.25401,0.73243)}{(0.37922,-0.33915)}{126}{141}{shift={(-0.62,-0.45)},scale=1.48}%
		\eclipseSample{161}{(0.21024,1.02002)}{(-0.24108,0.75026)}{(0.37774,-0.34057)}{127}{141}{shift={(-0.62,-0.45)},scale=1.48}%
		\eclipseSample{162}{(0.19817,0.99921)}{(-0.22771,0.76793)}{(0.3762,-0.34186)}{127}{142}{shift={(-0.62,-0.45)},scale=1.48}%
		\eclipseSample{163}{(0.18559,0.97779)}{(-0.21383,0.78545)}{(0.37462,-0.34303)}{127}{142}{shift={(-0.62,-0.45)},scale=1.48}%
		\eclipseSample{164}{(0.1724,0.95573)}{(-0.19939,0.80286)}{(0.37299,-0.34407)}{127}{142}{shift={(-0.62,-0.45)},scale=1.48}%
		\eclipseSample{165}{(0.15843,0.933)}{(-0.1843,0.82014)}{(0.37131,-0.34499)}{128}{142}{shift={(-0.62,-0.45)},scale=1.48}%
		\eclipseSample{166}{(0.14345,0.90959)}{(-0.16842,0.83733)}{(0.36959,-0.34577)}{128}{143}{shift={(-0.62,-0.45)},scale=1.48}%
		\eclipseSample{167}{(0.12716,0.88552)}{(-0.15157,0.85439)}{(0.36782,-0.34642)}{128}{143}{shift={(-0.62,-0.45)},scale=1.48}%
		\eclipseSample{168}{(0.10909,0.8609)}{(-0.13348,0.87125)}{(0.36601,-0.34695)}{128}{143}{shift={(-0.62,-0.45)},scale=1.48}%
		\eclipseSample{169}{(0.08864,0.83604)}{(-0.11379,0.88772)}{(0.36415,-0.34734)}{129}{143}{shift={(-0.62,-0.45)},scale=1.48}%
		\eclipseSample{170}{(0.0651,0.81168)}{(-0.09206,0.90336)}{(0.36225,-0.34759)}{129}{144}{shift={(-0.62,-0.45)},scale=1.48}%
		\eclipseSample{171}{(0.03797,0.78918)}{(-0.06802,0.91735)}{(0.36031,-0.34771)}{129}{144}{shift={(-0.62,-0.45)},scale=1.48}%
		\eclipseSample{172}{(0.00774,0.77022)}{(-0.04195,0.92866)}{(0.35833,-0.3477)}{129}{144}{shift={(-0.62,-0.45)},scale=1.48}%
		\eclipseSample{173}{(0.00774,0.77022)}{(-0.04195,0.92866)}{(0.35833,-0.3477)}{129}{144}{shift={(-0.62,-0.45)},scale=1.48}%
		\eclipseSample{174}{(0.00774,0.77022)}{(-0.04195,0.92866)}{(0.35833,-0.3477)}{129}{144}{shift={(-0.62,-0.45)},scale=1.48}%
		\eclipseSample{175}{(0.00774,0.77022)}{(-0.04195,0.92866)}{(0.35833,-0.3477)}{129}{144}{shift={(-0.62,-0.45)},scale=1.48}%
		\eclipseSample{176}{(0.00774,0.77022)}{(-0.04195,0.92866)}{(0.35833,-0.3477)}{129}{144}{shift={(-0.62,-0.45)},scale=1.48}%
		\eclipseSample{177}{(0.00774,0.77022)}{(-0.04195,0.92866)}{(0.35833,-0.3477)}{129}{144}{shift={(-0.62,-0.45)},scale=1.48}%
		\eclipseSample{178}{(0.00774,0.77022)}{(-0.04195,0.92866)}{(0.35833,-0.3477)}{129}{144}{shift={(-0.62,-0.45)},scale=1.48}%
		\eclipseSample{179}{(-0.03201,0.75269)}{(-0.00789,0.93832)}{(0.35577,-0.34748)}{130}{144}{shift={(-0.62,-0.45)},scale=1.48}%
		\eclipseSample{180}{(-0.0709,0.7409)}{(0.02593,0.94367)}{(0.35315,-0.34705)}{130}{145}{shift={(-0.62,-0.45)},scale=1.48}%
		\eclipseSample{181}{(-0.10771,0.73263)}{(0.05876,0.94604)}{(0.35047,-0.3464)}{130}{145}{shift={(-0.62,-0.45)},scale=1.48}%
		\eclipseSample{182}{(-0.14236,0.72625)}{(0.09057,0.9464)}{(0.34771,-0.34554)}{131}{145}{shift={(-0.62,-0.45)},scale=1.48}%
		\eclipseSample{183}{(-0.17513,0.72083)}{(0.12152,0.94531)}{(0.34489,-0.34445)}{131}{146}{shift={(-0.62,-0.45)},scale=1.48}%
		\eclipseSample{184}{(-0.2063,0.71584)}{(0.15177,0.9431)}{(0.342,-0.34315)}{131}{146}{shift={(-0.62,-0.45)},scale=1.48}%
		\eclipseSample{185}{(-0.23611,0.71097)}{(0.18145,0.93994)}{(0.33905,-0.34163)}{132}{146}{shift={(-0.62,-0.45)},scale=1.48}%
		\eclipseSample{186}{(-0.26472,0.70603)}{(0.21067,0.93594)}{(0.33604,-0.33989)}{132}{147}{shift={(-0.62,-0.45)},scale=1.48}%
		\eclipseSample{187}{(-0.2923,0.70091)}{(0.23951,0.93118)}{(0.33297,-0.33793)}{132}{147}{shift={(-0.62,-0.45)},scale=1.48}%
		\eclipseSample{188}{(-0.31892,0.69553)}{(0.26801,0.9257)}{(0.32984,-0.33575)}{132}{147}{shift={(-0.62,-0.45)},scale=1.48}%
		\eclipseSample{189}{(-0.34469,0.68984)}{(0.29622,0.91952)}{(0.32665,-0.33336)}{133}{148}{shift={(-0.62,-0.45)},scale=1.48}%
		\eclipseSample{190}{(-0.36966,0.6838)}{(0.32416,0.91267)}{(0.32341,-0.33074)}{133}{148}{shift={(-0.62,-0.45)},scale=1.48}%
		\eclipseSample{191}{(-0.39389,0.67741)}{(0.35186,0.90514)}{(0.32012,-0.3279)}{133}{148}{shift={(-0.62,-0.45)},scale=1.48}%
		\eclipseSample{192}{(-0.41741,0.67063)}{(0.37933,0.89695)}{(0.31678,-0.32483)}{134}{148}{shift={(-0.62,-0.45)},scale=1.48}%
		\eclipseSample{193}{(-0.44026,0.66347)}{(0.40658,0.8881)}{(0.31339,-0.32155)}{134}{150}{shift={(-0.62,-0.45)},scale=1.48}%
		\eclipseSample{194}{(-0.46246,0.65592)}{(0.4336,0.87859)}{(0.30997,-0.31803)}{134}{151}{shift={(-0.62,-0.45)},scale=1.48}%
		\eclipseSample{195}{(-0.48404,0.64796)}{(0.46041,0.86841)}{(0.3065,-0.3143)}{135}{152}{shift={(-0.62,-0.45)},scale=1.48}%
		\eclipseSample{196}{(-0.50501,0.63961)}{(0.48699,0.85756)}{(0.303,-0.31033)}{135}{153}{shift={(-0.62,-0.45)},scale=1.48}%
		\eclipseSample{197}{(-0.52538,0.63087)}{(0.51335,0.84605)}{(0.29947,-0.30614)}{135}{155}{shift={(-0.62,-0.45)},scale=1.48}%
		\eclipseSample{198}{(-0.54517,0.62172)}{(0.53946,0.83386)}{(0.29591,-0.30172)}{136}{156}{shift={(-0.62,-0.45)},scale=1.48}%
		\eclipseSample{199}{(-0.61949,0.58067)}{(0.64248,0.77747)}{(0.2813,-0.28147)}{137}{161}{shift={(-0.62,-0.45)},scale=1.48}%
		\eclipseSample{200}{(-0.68458,0.53335)}{(0.74027,0.7096)}{(0.26662,-0.2574)}{138}{166}{shift={(-0.62,-0.45)},scale=1.48}%
		\eclipseSample{201}{(-0.74036,0.48001)}{(0.83128,0.63007)}{(0.25223,-0.22952)}{139}{171}{shift={(-0.62,-0.45)},scale=1.48}%
		\eclipseSample{202}{(-0.78649,0.421)}{(0.91362,0.53897)}{(0.23857,-0.19789)}{141}{182}{shift={(-0.62,-0.45)},scale=1.48}%
		\eclipseSample{203}{(-0.82241,0.35671)}{(0.98509,0.43686)}{(0.22609,-0.16272)}{142}{186}{shift={(-0.62,-0.45)},scale=1.48}%
		\eclipseSample{204}{(-0.84741,0.28764)}{(1.04337,0.32489)}{(0.21527,-0.12437)}{143}{190}{shift={(-0.62,-0.45)},scale=1.48}%
		\eclipseSample{205}{(-0.86066,0.21446)}{(1.08629,0.20496)}{(0.20653,-0.08341)}{144}{194}{shift={(-0.62,-0.45)},scale=1.48}%
		\eclipseSample{206}{(-0.86121,0.13803)}{(1.11215,0.07965)}{(0.20014,-0.04062)}{146}{198}{shift={(-0.62,-0.45)},scale=1.48}%
		\eclipseSample{207}{(-0.84812,0.05945)}{(1.12004,-0.04794)}{(0.19621,0.00307)}{147}{199}{shift={(-0.62,-0.45)},scale=1.48}%
		\eclipseSample{208}{(-0.82045,-0.01989)}{(1.11003,-0.17455)}{(0.19456,0.04662)}{148}{200}{shift={(-0.62,-0.45)},scale=1.48}%
		\eclipseSample{209}{(-0.77742,-0.09834)}{(1.08314,-0.29722)}{(0.19483,0.08906)}{152}{201}{shift={(-0.62,-0.45)},scale=1.48}%
		\eclipseSample{210}{(-0.71841,-0.17401)}{(1.04107,-0.41354)}{(0.19649,0.12949)}{157}{202}{shift={(-0.62,-0.45)},scale=1.48}%
		\eclipseSample{211}{(-0.643,-0.24477)}{(0.98584,-0.52182)}{(0.19899,0.16717)}{162}{203}{shift={(-0.62,-0.45)},scale=1.48}%
		\eclipseSample{212}{(-0.55102,-0.30828)}{(0.91952,-0.62102)}{(0.20177,0.2015)}{167}{204}{shift={(-0.62,-0.45)},scale=1.48}%
		\eclipseSample{213}{(-0.44249,-0.36199)}{(0.84398,-0.71061)}{(0.20438,0.23195)}{172}{205}{shift={(-0.62,-0.45)},scale=1.48}%
		\eclipseSample{214}{(-0.31771,-0.40315)}{(0.76073,-0.79036)}{(0.20647,0.25806)}{182}{206}{shift={(-0.62,-0.45)},scale=1.48}%
		\eclipseSample{215}{(-0.17728,-0.42886)}{(0.67088,-0.86014)}{(0.20787,0.27936)}{186}{207}{shift={(-0.62,-0.45)},scale=1.48}%
		\eclipseSample{216}{(-0.0223,-0.43634)}{(0.57508,-0.9196)}{(0.20857,0.29535)}{190}{208}{shift={(-0.62,-0.45)},scale=1.48}%
		\eclipseSample{217}{(0.14497,-0.42383)}{(0.4737,-0.96771)}{(0.20883,0.3055)}{194}{209}{shift={(-0.62,-0.45)},scale=1.48}%
		\eclipseSample{218}{(0.31891,-0.39152)}{(0.36788,-1.00253)}{(0.20919,0.30936)}{198}{210}{shift={(-0.62,-0.45)},scale=1.48}%
		\eclipseSample{219}{(0.48914,-0.3396)}{(0.26049,-1.0232)}{(0.21051,0.30674)}{199}{211}{shift={(-0.62,-0.45)},scale=1.48}%
		\eclipseSample{220}{(0.64554,-0.2671)}{(0.15399,-1.03135)}{(0.21367,0.2979)}{200}{212}{shift={(-0.62,-0.45)},scale=1.48}%
		\eclipseSample{221}{(0.7818,-0.17519)}{(0.04931,-1.02872)}{(0.2194,0.28346)}{201}{213}{shift={(-0.62,-0.45)},scale=1.48}%
		\eclipseSample{222}{(0.89434,-0.06771)}{(-0.05312,-1.01626)}{(0.22813,0.26422)}{202}{214}{shift={(-0.62,-0.45)},scale=1.48}%
		\eclipseSample{223}{(0.98143,0.05031)}{(-0.15279,-0.99443)}{(0.23998,0.24106)}{203}{215}{shift={(-0.62,-0.45)},scale=1.48}%
		\eclipseSample{224}{(1.04281,0.17363)}{(-0.24907,-0.9635)}{(0.25485,0.21483)}{204}{216}{shift={(-0.62,-0.45)},scale=1.48}%
		\eclipseSample{225}{(1.07939,0.29744)}{(-0.34121,-0.92373)}{(0.27239,0.18632)}{205}{217}{shift={(-0.62,-0.45)},scale=1.48}%
		\eclipseSample{226}{(1.09294,0.41755)}{(-0.42837,-0.87543)}{(0.29215,0.15623)}{206}{218}{shift={(-0.62,-0.45)},scale=1.48}%
		\eclipseSample{227}{(1.08581,0.5306)}{(-0.50971,-0.81906)}{(0.31356,0.12517)}{207}{219}{shift={(-0.62,-0.45)},scale=1.48}%
		\eclipseSample{228}{(1.06067,0.63405)}{(-0.58443,-0.7552)}{(0.33601,0.09369)}{208}{220}{shift={(-0.62,-0.45)},scale=1.48}%
		\eclipseSample{229}{(1.02028,0.72613)}{(-0.65179,-0.68459)}{(0.3589,0.06223)}{209}{221}{shift={(-0.62,-0.45)},scale=1.48}%
		\eclipseSample{230}{(0.96728,0.8057)}{(-0.7112,-0.60808)}{(0.38171,0.03116)}{210}{222}{shift={(-0.62,-0.45)},scale=1.48}%
		\eclipseSample{231}{(0.90412,0.87219)}{(-0.76225,-0.52656)}{(0.40394,0.00081)}{211}{223}{shift={(-0.62,-0.45)},scale=1.48}%
		\eclipseSample{232}{(0.83297,0.92538)}{(-0.80464,-0.44099)}{(0.42521,-0.02856)}{212}{224}{shift={(-0.62,-0.45)},scale=1.48}%
		\eclipseSample{233}{(0.75573,0.9653)}{(-0.83826,-0.35228)}{(0.44521,-0.05673)}{213}{225}{shift={(-0.62,-0.45)},scale=1.48}%
		\eclipseSample{234}{(0.67399,0.99217)}{(-0.86311,-0.26129)}{(0.46368,-0.0835)}{214}{226}{shift={(-0.62,-0.45)},scale=1.48}%
		\eclipseSample{235}{(0.58912,1.00625)}{(-0.87927,-0.16884)}{(0.48045,-0.10873)}{215}{227}{shift={(-0.62,-0.45)},scale=1.48}%
		\eclipseSample{236}{(0.50225,1.00784)}{(-0.88689,-0.07563)}{(0.49538,-0.13227)}{216}{228}{shift={(-0.62,-0.45)},scale=1.48}%
		\eclipseSample{237}{(0.41436,0.99721)}{(-0.88615,0.01771)}{(0.50838,-0.15401)}{217}{229}{shift={(-0.62,-0.45)},scale=1.48}%
		\eclipseSample{238}{(0.32624,0.97458)}{(-0.87724,0.11065)}{(0.51937,-0.17385)}{218}{230}{shift={(-0.62,-0.45)},scale=1.48}%
		\eclipseSample{239}{(0.23855,0.9401)}{(-0.86029,0.20272)}{(0.52829,-0.19169)}{219}{231}{shift={(-0.62,-0.45)},scale=1.48}%
		\eclipseSample{240}{(0.15178,0.89384)}{(-0.83539,0.29355)}{(0.53508,-0.20746)}{220}{232}{shift={(-0.62,-0.45)},scale=1.48}%
		\eclipseSample{241}{(0.0662,0.83576)}{(-0.80245,0.38286)}{(0.53968,-0.22108)}{221}{233}{shift={(-0.62,-0.45)},scale=1.48}%
		\eclipseSample{242}{(-0.01834,0.76572)}{(-0.76111,0.47042)}{(0.54203,-0.23246)}{222}{234}{shift={(-0.62,-0.45)},scale=1.48}%
		\eclipseSample{243}{(-0.1029,0.68365)}{(-0.71043,0.55602)}{(0.54204,-0.24155)}{223}{235}{shift={(-0.62,-0.45)},scale=1.48}%
		\eclipseSample{244}{(-0.19055,0.59025)}{(-0.64815,0.63901)}{(0.53962,-0.24829)}{224}{236}{shift={(-0.62,-0.45)},scale=1.48}%
		\eclipseSample{245}{(-0.28773,0.49077)}{(-0.56997,0.71615)}{(0.53465,-0.25265)}{225}{237}{shift={(-0.62,-0.45)},scale=1.48}%
		\eclipseSample{246}{(-0.39589,0.40024)}{(-0.47463,0.77849)}{(0.52704,-0.25466)}{226}{238}{shift={(-0.62,-0.45)},scale=1.48}%
		\eclipseSample{247}{(-0.50082,0.32587)}{(-0.37054,0.8219)}{(0.51676,-0.25436)}{227}{239}{shift={(-0.62,-0.45)},scale=1.48}%
		\eclipseSample{248}{(-0.59335,0.26027)}{(-0.26334,0.85089)}{(0.50384,-0.25176)}{228}{240}{shift={(-0.62,-0.45)},scale=1.48}%
		\eclipseSample{249}{(-0.67277,0.19775)}{(-0.15377,0.86863)}{(0.48836,-0.24682)}{229}{241}{shift={(-0.62,-0.45)},scale=1.48}%
		\eclipseSample{250}{(-0.73998,0.13598)}{(-0.04163,0.87601)}{(0.4704,-0.2394)}{230}{242}{shift={(-0.62,-0.45)},scale=1.48}%
		\eclipseSample{251}{(-0.79583,0.07413)}{(0.07314,0.87278)}{(0.45009,-0.22931)}{231}{243}{shift={(-0.62,-0.45)},scale=1.48}%
		\eclipseSample{252}{(-0.84086,0.01197)}{(0.19025,0.85801)}{(0.42757,-0.2163)}{232}{244}{shift={(-0.62,-0.45)},scale=1.48}%
		\eclipseSample{253}{(-0.87543,-0.05043)}{(0.30899,0.83039)}{(0.40307,-0.20003)}{233}{245}{shift={(-0.62,-0.45)},scale=1.48}%
		\eclipseSample{254}{(-0.89966,-0.11286)}{(0.42812,0.78826)}{(0.37692,-0.18014)}{234}{246}{shift={(-0.62,-0.45)},scale=1.48}%
		\eclipseSample{255}{(-0.91357,-0.17494)}{(0.5456,0.72981)}{(0.34963,-0.15621)}{235}{247}{shift={(-0.62,-0.45)},scale=1.48}%
		\eclipseSample{256}{(-0.91705,-0.2362)}{(0.65843,0.65331)}{(0.32195,-0.1279)}{236}{248}{shift={(-0.62,-0.45)},scale=1.48}%
		\eclipseSample{257}{(-0.90993,-0.29606)}{(0.76241,0.55766)}{(0.29489,-0.09501)}{237}{249}{shift={(-0.62,-0.45)},scale=1.48}%
		\eclipseSample{258}{(-0.89201,-0.35378)}{(0.85231,0.44308)}{(0.26972,-0.0577)}{238}{250}{shift={(-0.62,-0.45)},scale=1.48}%
		\eclipseSample{259}{(-0.86311,-0.4085)}{(0.92258,0.31199)}{(0.24782,-0.01672)}{239}{251}{shift={(-0.62,-0.45)},scale=1.48}%
		\eclipseSample{260}{(-0.82315,-0.45926)}{(0.96869,0.16922)}{(0.2303,0.02658)}{240}{252}{shift={(-0.62,-0.45)},scale=1.48}%
		\eclipseSample{261}{(-0.77216,-0.50504)}{(0.98857,0.02124)}{(0.21768,0.07045)}{241}{253}{shift={(-0.62,-0.45)},scale=1.48}%
		\eclipseSample{262}{(-0.71028,-0.54478)}{(0.98306,-0.12546)}{(0.20978,0.11308)}{242}{254}{shift={(-0.62,-0.45)},scale=1.48}%
		\eclipseSample{263}{(-0.63772,-0.57745)}{(0.95513,-0.26579)}{(0.20588,0.15307)}{243}{255}{shift={(-0.62,-0.45)},scale=1.48}%
		\eclipseSample{264}{(-0.55471,-0.602)}{(0.90868,-0.39655)}{(0.20504,0.18944)}{244}{256}{shift={(-0.62,-0.45)},scale=1.48}%
		\eclipseSample{265}{(-0.46142,-0.61736)}{(0.84748,-0.51615)}{(0.20634,0.22164)}{245}{257}{shift={(-0.62,-0.45)},scale=1.48}%
		\eclipseSample{266}{(-0.35787,-0.6224)}{(0.77467,-0.6241)}{(0.20901,0.24939)}{246}{258}{shift={(-0.62,-0.45)},scale=1.48}%
		\eclipseSample{267}{(-0.24386,-0.61587)}{(0.69256,-0.72051)}{(0.21244,0.27251)}{247}{259}{shift={(-0.62,-0.45)},scale=1.48}%
		\eclipseSample{268}{(-0.11878,-0.59653)}{(0.60252,-0.80556)}{(0.21619,0.29087)}{248}{260}{shift={(-0.62,-0.45)},scale=1.48}%
		\eclipseSample{269}{(0.01853,-0.5637)}{(0.50492,-0.87895)}{(0.21999,0.30429)}{249}{261}{shift={(-0.62,-0.45)},scale=1.48}%
		\eclipseSample{270}{(0.16897,-0.51899)}{(0.39955,-0.93868)}{(0.22377,0.31252)}{250}{262}{shift={(-0.62,-0.45)},scale=1.48}%
		\eclipseSample{271}{(0.32771,-0.46635)}{(0.28864,-0.98107)}{(0.22768,0.31522)}{251}{263}{shift={(-0.62,-0.45)},scale=1.48}%
		\eclipseSample{272}{(0.48294,-0.40345)}{(0.17754,-1.00654)}{(0.23217,0.31215)}{252}{264}{shift={(-0.62,-0.45)},scale=1.48}%
		\eclipseSample{273}{(0.62613,-0.3238)}{(0.06885,-1.01891)}{(0.23787,0.3033)}{253}{265}{shift={(-0.62,-0.45)},scale=1.48}%
		\eclipseSample{274}{(0.75195,-0.2248)}{(-0.03702,-1.02064)}{(0.24546,0.28888)}{254}{266}{shift={(-0.62,-0.45)},scale=1.48}%
		\eclipseSample{275}{(0.85558,-0.10771)}{(-0.13986,-1.01294)}{(0.25563,0.26939)}{255}{267}{shift={(-0.62,-0.45)},scale=1.48}%
		\eclipseSample{276}{(0.93263,0.02364)}{(-0.23933,-0.99648)}{(0.26894,0.24557)}{256}{268}{shift={(-0.62,-0.45)},scale=1.48}%
		\eclipseSample{277}{(0.97977,0.16354)}{(-0.33497,-0.97174)}{(0.28578,0.21841)}{257}{269}{shift={(-0.62,-0.45)},scale=1.48}%
		\eclipseSample{278}{(0.99548,0.30502)}{(-0.42621,-0.93918)}{(0.30623,0.18904)}{258}{270}{shift={(-0.62,-0.45)},scale=1.48}%
		\eclipseSample{279}{(0.98048,0.44081)}{(-0.51249,-0.8993)}{(0.33005,0.1587)}{259}{271}{shift={(-0.62,-0.45)},scale=1.48}%
		\eclipseSample{280}{(0.9377,0.5643)}{(-0.59329,-0.85268)}{(0.35667,0.12852)}{260}{272}{shift={(-0.62,-0.45)},scale=1.48}%
		\eclipseSample{281}{(0.87173,0.6704)}{(-0.66815,-0.79996)}{(0.38528,0.09943)}{261}{273}{shift={(-0.62,-0.45)},scale=1.48}%
		\eclipseSample{282}{(0.78797,0.7559)}{(-0.73676,-0.74185)}{(0.41499,0.07208)}{262}{274}{shift={(-0.62,-0.45)},scale=1.48}%
		\eclipseSample{283}{(0.6918,0.81936)}{(-0.7989,-0.67907)}{(0.44495,0.04686)}{263}{275}{shift={(-0.62,-0.45)},scale=1.48}%
		\eclipseSample{284}{(0.58807,0.86068)}{(-0.85448,-0.61231)}{(0.47441,0.02397)}{264}{276}{shift={(-0.62,-0.45)},scale=1.48}%
		\eclipseSample{285}{(0.48085,0.88069)}{(-0.9035,-0.54219)}{(0.50275,0.00344)}{265}{277}{shift={(-0.61999,-0.45)},scale=1.48}%
		\eclipseSample{286}{(0.37338,0.88067)}{(-0.94601,-0.46929)}{(0.52949,-0.01478)}{266}{278}{shift={(-0.61768,-0.44832)},scale=1.47821}%
		\eclipseSample{287}{(0.26824,0.86211)}{(-0.9821,-0.39409)}{(0.55429,-0.03079)}{267}{279}{shift={(-0.6114,-0.44376)},scale=1.47334}%
		\eclipseSample{288}{(0.1674,0.82654)}{(-1.01186,-0.317)}{(0.57686,-0.04473)}{268}{280}{shift={(-0.60143,-0.43652)},scale=1.46562}%
		\eclipseSample{289}{(0.07239,0.77543)}{(-1.03537,-0.23836)}{(0.59698,-0.05673)}{269}{281}{shift={(-0.58806,-0.42682)},scale=1.45527}%
		\eclipseSample{290}{(-0.01565,0.71016)}{(-1.05264,-0.15843)}{(0.61451,-0.06692)}{270}{282}{shift={(-0.57159,-0.41486)},scale=1.44252}%
		\eclipseSample{291}{(-0.09589,0.63199)}{(-1.06361,-0.07742)}{(0.62929,-0.07544)}{271}{283}{shift={(-0.5523,-0.40086)},scale=1.42759}%
		\eclipseSample{292}{(-0.16785,0.54214)}{(-1.06812,0.00452)}{(0.64121,-0.08245)}{272}{284}{shift={(-0.53049,-0.38503)},scale=1.4107}%
		\eclipseSample{293}{(-0.23147,0.44185)}{(-1.06576,0.08723)}{(0.65016,-0.08809)}{273}{285}{shift={(-0.50645,-0.36758)},scale=1.39209}%
		\eclipseSample{294}{(-0.28723,0.33256)}{(-1.05588,0.17048)}{(0.65606,-0.0925)}{274}{286}{shift={(-0.48046,-0.34872)},scale=1.37197}%
		\eclipseSample{295}{(-0.33622,0.21641)}{(-1.03754,0.25366)}{(0.65882,-0.09588)}{275}{287}{shift={(-0.45283,-0.32866)},scale=1.35057}%
		\eclipseSample{296}{(-0.37957,0.09663)}{(-1.00988,0.33554)}{(0.6584,-0.09838)}{276}{288}{shift={(-0.42383,-0.30762)},scale=1.32812}%
		\eclipseSample{297}{(-0.40724,0.01083)}{(-0.98425,0.39247)}{(0.65615,-0.09974)}{277}{289}{shift={(-0.40238,-0.29205)},scale=1.31152}%
		\eclipseSample{298}{(-0.43156,-0.0735)}{(-0.95414,0.44734)}{(0.65227,-0.10081)}{278}{290}{shift={(-0.38049,-0.27616)},scale=1.29457}%
		\eclipseSample{299}{(-0.45188,-0.15554)}{(-0.92002,0.49988)}{(0.64679,-0.10164)}{279}{290}{shift={(-0.35826,-0.26003)},scale=1.27736}%
		\eclipseSample{300}{(-0.4676,-0.23489)}{(-0.88231,0.55002)}{(0.63972,-0.10227)}{279}{291}{shift={(-0.33581,-0.24373)},scale=1.25998}%
		\eclipseSample{301}{(-0.47837,-0.31137)}{(-0.84136,0.59777)}{(0.63109,-0.10274)}{280}{292}{shift={(-0.31323,-0.22734)},scale=1.2425}%
		\eclipseSample{302}{(-0.48398,-0.38489)}{(-0.79734,0.64317)}{(0.62093,-0.10306)}{281}{293}{shift={(-0.29064,-0.21095)},scale=1.22501}%
		\eclipseSample{303}{(-0.48438,-0.45536)}{(-0.7504,0.68622)}{(0.60926,-0.10325)}{281}{293}{shift={(-0.26813,-0.19461)},scale=1.20759}%
		\eclipseSample{304}{(-0.47957,-0.52269)}{(-0.70059,0.7269)}{(0.59608,-0.10332)}{282}{294}{shift={(-0.24583,-0.17843)},scale=1.19032}%
		\eclipseSample{305}{(-0.46963,-0.58677)}{(-0.64792,0.76514)}{(0.58142,-0.10327)}{283}{295}{shift={(-0.22383,-0.16246)},scale=1.17329}%
		\eclipseSample{306}{(-0.45462,-0.64743)}{(-0.59242,0.8008)}{(0.5653,-0.10309)}{284}{295}{shift={(-0.20225,-0.14679)},scale=1.15658}%
		\eclipseSample{307}{(-0.43464,-0.7045)}{(-0.53407,0.83374)}{(0.54771,-0.10276)}{284}{296}{shift={(-0.18118,-0.1315)},scale=1.14027}%
		\eclipseSample{308}{(-0.4098,-0.75774)}{(-0.47286,0.86375)}{(0.52868,-0.10228)}{285}{297}{shift={(-0.16074,-0.11667)},scale=1.12444}%
		\eclipseSample{309}{(-0.38019,-0.80691)}{(-0.40879,0.89057)}{(0.50823,-0.10161)}{286}{298}{shift={(-0.14103,-0.10236)},scale=1.10919}%
		\eclipseSample{310}{(-0.34594,-0.85171)}{(-0.34186,0.91391)}{(0.48636,-0.10072)}{286}{299}{shift={(-0.12216,-0.08867)},scale=1.09458}%
		\eclipseSample{311}{(-0.30716,-0.89181)}{(-0.27212,0.93342)}{(0.46311,-0.09958)}{287}{300}{shift={(-0.10424,-0.07566)},scale=1.0807}%
		\eclipseSample{312}{(-0.26401,-0.92683)}{(-0.19963,0.9487)}{(0.43851,-0.09815)}{288}{301}{shift={(-0.08737,-0.06341)},scale=1.06764}%
		\eclipseSample{313}{(-0.21664,-0.95636)}{(-0.1245,0.9593)}{(0.41262,-0.09637)}{289}{302}{shift={(-0.07166,-0.05201)},scale=1.05548}%
		\eclipseSample{314}{(-0.16527,-0.97993)}{(-0.04692,0.96472)}{(0.38552,-0.09419)}{289}{303}{shift={(-0.05722,-0.04153)},scale=1.0443}%
		\eclipseSample{315}{(-0.11016,-0.99701)}{(0.03284,0.96442)}{(0.35731,-0.09155)}{290}{304}{shift={(-0.04415,-0.03204)},scale=1.03418}%
		\eclipseSample{316}{(-0.05164,-1.00705)}{(0.11442,0.95783)}{(0.32814,-0.0884)}{291}{305}{shift={(-0.03256,-0.02363)},scale=1.02521}%
		\eclipseSample{317}{(0.00987,-1.00943)}{(0.1973,0.94436)}{(0.29819,-0.08468)}{291}{306}{shift={(-0.02256,-0.01637)},scale=1.01746}%
		\eclipseSample{318}{(0.07385,-1.00353)}{(0.28084,0.92348)}{(0.26771,-0.08034)}{292}{307}{shift={(-0.01425,-0.01034)},scale=1.01103}%
		\eclipseSample{319}{(0.13964,-0.9887)}{(0.36424,0.8947)}{(0.237,-0.07537)}{293}{308}{shift={(-0.00774,-0.00562)},scale=1.00599}%
		\eclipseSample{320}{(0.20644,-0.96432)}{(0.44654,0.8577)}{(0.2064,-0.06978)}{294}{309}{shift={(-0.00314,-0.00228)},scale=1.00243}%
		\eclipseSample{321}{(0.23949,-0.94859)}{(0.48644,0.83635)}{(0.19146,-0.0668)}{294}{310}{shift={(-0.00161,-0.00117)},scale=1.00124}%
		\eclipseSample{322}{(0.27244,-0.93033)}{(0.52569,0.81294)}{(0.17671,-0.06369)}{294}{310}{shift={(-0.00057,-0.00042)},scale=1.00044}%
		\eclipseSample{323}{(0.30513,-0.90949)}{(0.56415,0.78751)}{(0.16219,-0.06045)}{295}{311}{shift={(-0.00006,-0.00004)},scale=1.00005}%
		\eclipseSample{324}{(0.33743,-0.88601)}{(0.60169,0.76007)}{(0.14796,-0.05712)}{295}{311}{shift={(0,0)},scale=1}%
		\eclipseSample{325}{(0.36919,-0.85985)}{(0.63817,0.73066)}{(0.13408,-0.05369)}{295}{312}{shift={(0,0)},scale=1}%
		\eclipseSample{326}{(0.40023,-0.83098)}{(0.67348,0.69935)}{(0.1206,-0.05019)}{296}{312}{shift={(0,0)},scale=1}%
		\eclipseSample{327}{(0.43039,-0.79936)}{(0.7075,0.66619)}{(0.10757,-0.04664)}{296}{313}{shift={(0,0)},scale=1}%
		\eclipseSample{328}{(0.45949,-0.76499)}{(0.7401,0.63126)}{(0.09505,-0.04307)}{296}{313}{shift={(0,0)},scale=1}%
		\eclipseSample{329}{(0.48735,-0.72784)}{(0.7712,0.59466)}{(0.0831,-0.03949)}{297}{314}{shift={(0,0)},scale=1}%
		\eclipseSample{330}{(0.51379,-0.68793)}{(0.80071,0.55646)}{(0.07176,-0.03593)}{297}{314}{shift={(0,0)},scale=1}%
		\eclipseSample{331}{(0.5386,-0.64525)}{(0.82853,0.51676)}{(0.06108,-0.0324)}{298}{314}{shift={(0,0)},scale=1}%
		\eclipseSample{332}{(0.56159,-0.59981)}{(0.85461,0.47565)}{(0.05111,-0.02894)}{298}{315}{shift={(0,0)},scale=1}%
		\eclipseSample{333}{(0.58256,-0.55165)}{(0.87887,0.43323)}{(0.0419,-0.02556)}{299}{315}{shift={(0,0)},scale=1}%
		\eclipseSample{334}{(0.60131,-0.50078)}{(0.90127,0.38956)}{(0.03349,-0.02227)}{299}{316}{shift={(0,0)},scale=1}%
		\eclipseSample{335}{(0.61764,-0.44723)}{(0.92173,0.34473)}{(0.02592,-0.0191)}{300}{316}{shift={(0,0)},scale=1}%
		\eclipseSample{336}{(0.63138,-0.39102)}{(0.94021,0.29878)}{(0.01924,-0.01604)}{300}{317}{shift={(0,0)},scale=1}%
		\eclipseSample{337}{(0.64237,-0.33218)}{(0.95662,0.25175)}{(0.01349,-0.01311)}{301}{317}{shift={(0,0)},scale=1}%
		\eclipseSample{338}{(0.65052,-0.2707)}{(0.97086,0.20363)}{(0.00871,-0.0103)}{301}{318}{shift={(0,0)},scale=1}%
		\eclipseSample{339}{(0.6559,-0.20659)}{(0.98273,0.15438)}{(0.00493,-0.00761)}{302}{318}{shift={(0,0)},scale=1}%
		\eclipseSample{340}{(0.65877,-0.13986)}{(0.99192,0.10395)}{(0.00221,-0.00501)}{302}{319}{shift={(0,0)},scale=1}%
		\eclipseSample{341}{(0.65982,-0.07072)}{(0.99789,0.05237)}{(0.00055,-0.00248)}{303}{319}{shift={(0,0)},scale=1}%
		\newsavebox{\eclipseMovie}
		\begin{lrbox}{\eclipseMovie}%
			\begin{animateinline}[poster=last,autoplay,autopause]{24}%
				\multiframe{343}{iEclipse=0+1}{%
					\ifnum\iEclipse=342\relax
					\setlength{\fboxsep}{6pt}\raisebox{6pt}{\colorbox{white}{\usebox{\eclipsePoster}}}%
					\else
					\csname eclipseFrame\iEclipse\endcsname
					\fi}%
			\end{animateinline}%
		\end{lrbox}%
		\scalebox{1.22}{%
			\leavevmode\rlap{\usebox{\eclipsePoster}}%
			\rlap{\kern-6pt\raisebox{-6pt}[0pt][0pt]{\usebox{\eclipseMovie}}}%
			\phantom{\usebox{\eclipsePoster}}%
		}
		\caption{\textbf{An eclipse.}
			The ellipses and arrows illustrate the orbits and directions of travel of bodies 1 and 2 around body 3 at an eclipse. The dashed arrow starts at body~3 at $x_3$ and passes through $x_1$ and $x_2$ (an eclipse), so the difference between their orbital radii equals the distance between the bodies. The plot is animated when viewed in a supporting tool (e.g., Adobe Acrobat). The animation traces all three bodies under mutual gravity.} 
		\label{fig:encounter-orbits}
	\end{figure}
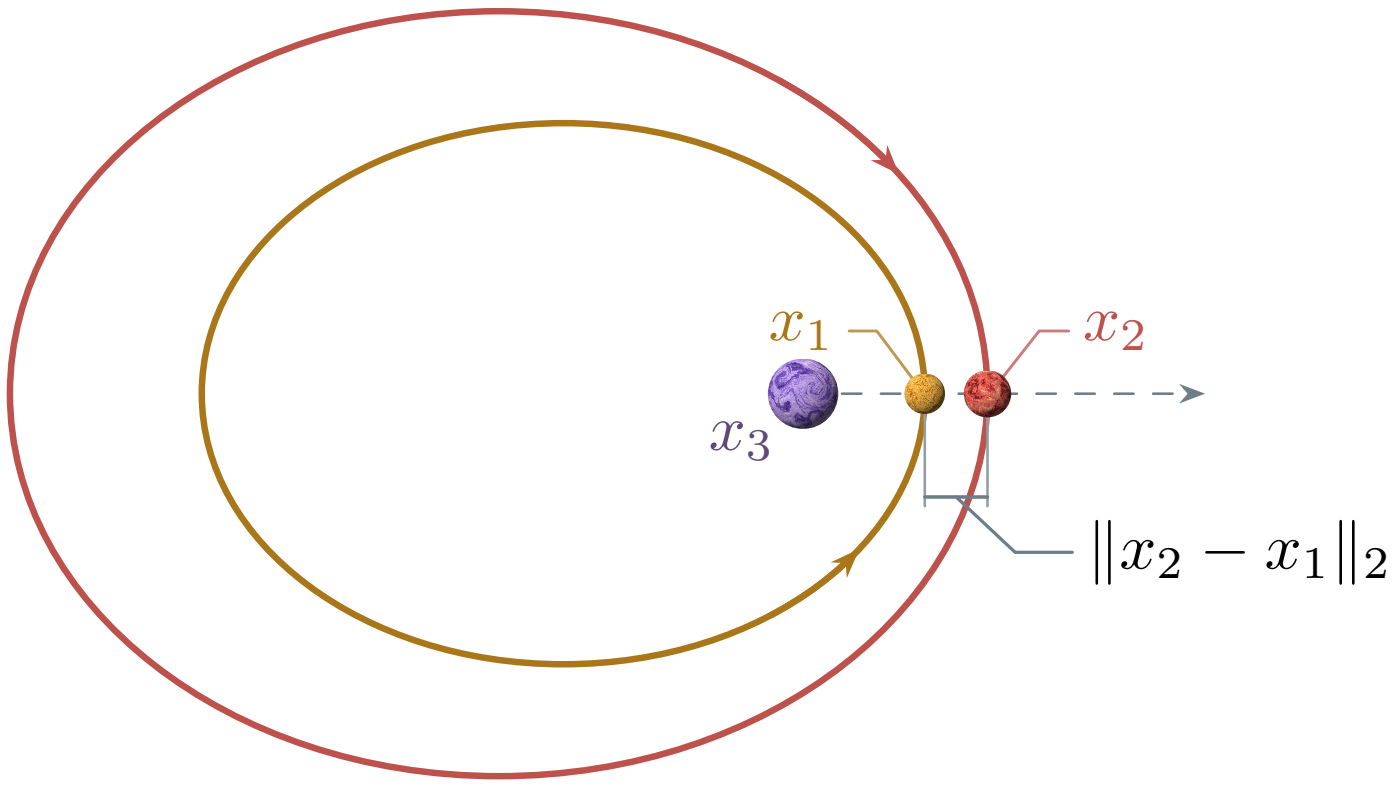

	This transformation (or reduction in the language of theoretical computer science) encodes a closed quantified Boolean formula $\Phi$ (see Methods) in a sequence of \emph{encounters}: close approaches of bodies~1 and~2 as they orbit body~3 (see Figure~\ref{fig:encounter-orbits}). 
	To estimate when bodies~1 and~2 will pass close to each other, we first consider only the gravity of body~3. In this simpler setting, body~3 stays at a fixed position, and we can calculate the motion of bodies~1 and~2 independently along their Keplerian orbits around Body 3. We choose for Bodies 1,2 different orbital periods with a rational ratio, so that both bodies eventually return to their starting positions at the same time after completing different numbers of orbits.
	Observe that the shortest positive time \(T\) at which this happens is their common period (e.g., if their periods are 2 and 3 years, respectively, then their common period is 6 years). 
	We consider the time interval $[0,T], [T,2T], \ldots$ as {\em blocks}.
	An \emph{eclipse} occurs when an observer on body~3 sees body~1 directly behind body~2 or vice versa (see Figure~\ref{fig:encounter-orbits}). Let \(N\) be the number of eclipses in each block.

	To yield logical computation out of this system, we do the following. 
	In the full three-body motion, all three bodies pull on one another, but the eclipse times calculated using only the gravity of body~3 still roughly predict the true eclipse times. We choose the initial conditions so that, near certain eclipse times, bodies~1 and~2 pass close enough for their mutual attraction to bend their paths in a way that implements one step in evaluating the formula \(\Phi\). This change in direction is called \emph{gravitational deflection}~\cite[Sec.~1.3.1]{binney-scattering}.

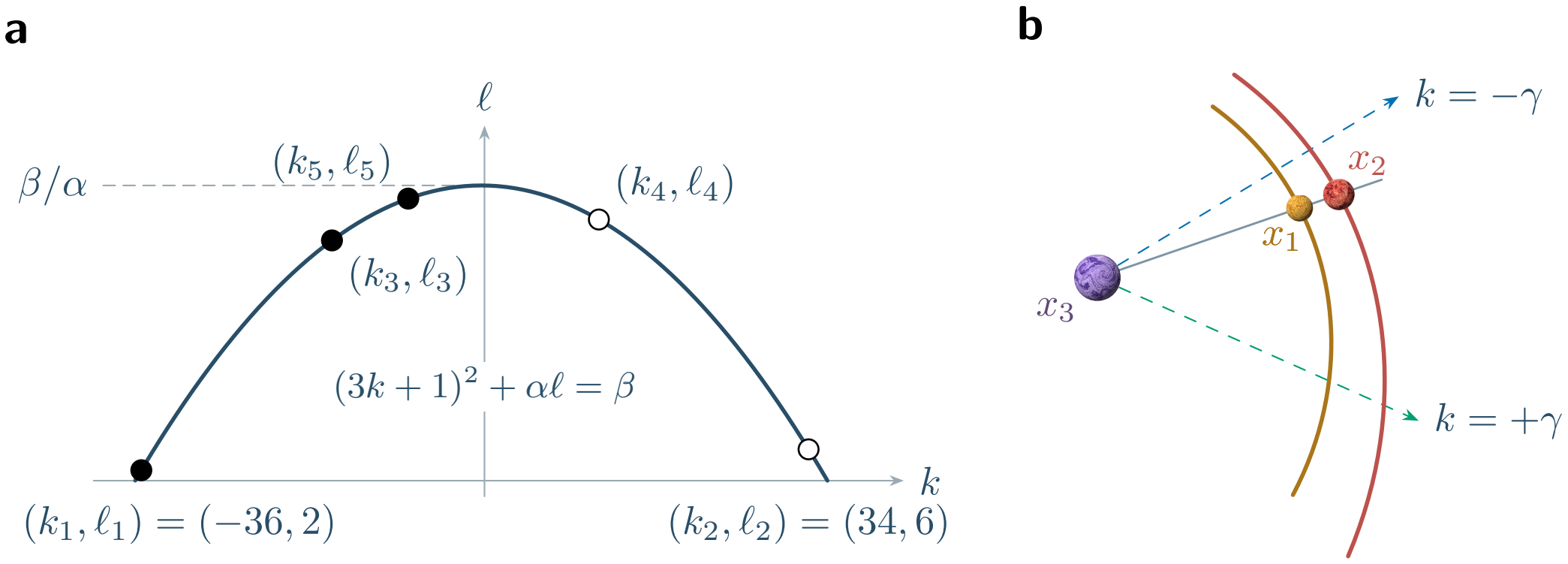
\begin{figure}[H]
		\centering
		\definecolor{gridnegative}{HTML}{0072B2}
		\definecolor{gridpositive}{HTML}{009E73}
		\begin{tikzpicture}[x=.084cm,y=.046cm,font=\small,line cap=round,line join=round]
			\definecolor{gridink}{HTML}{284E68}
			\definecolor{gridgray}{HTML}{9BAAB3}
			\draw[gridgray,densely dashed] (-40,56.519)--(0,56.519);
			\node[left,text=gridink] at (-40,56.519) {$\beta/\alpha$};
			\draw[gridgray,-{Stealth[length=3.6pt]}] (-41,0)--(44,0) node[right,text=gridink] {$k$};
			\draw[gridgray,-{Stealth[length=3.6pt]}] (0,-3)--(0,68) node[above,text=gridink] {$\ell$};
			\draw[gridink,line width=1pt] plot[domain=-36.64:35.98,samples=85]
			(\x,{(11869-(3*\x+1)^2)/210});
			\foreach \k/\ell/\pointfill in {-36/2/black,34/6/white,-16/46/black,12/50/white,-8/54/black}
			\filldraw[fill=\pointfill,draw=black,line width=.5pt] (\k,\ell) circle[radius=2.5pt];
			\node[below,text=gridink] at (-32,-1.5) {$(k_1,\ell_1)=(-36,2)$};
			\node[below,text=gridink] at (34,-1.5) {$(k_2,\ell_2)=(34,6)$};
			\node[below right,text=gridink] at (-16,46) {$(k_3,\ell_3)$};
			\node[above right,text=gridink] at (12,50) {$(k_4,\ell_4)$};
			\node[above left,text=gridink] at (-8,54) {$(k_5,\ell_5)$};
			\node[text=gridink,font=\footnotesize,fill=white,inner sep=1.2pt] at (0,18) {$(3k+1)^2+\alpha\ell=\beta$};
			\node[anchor=south west,inner sep=0pt,font=\sffamily\bfseries\large]
			at ([yshift=6pt]current bounding box.north west) {a};
		\end{tikzpicture}\hspace{.45cm}%
		\begin{tikzpicture}[x=1cm,y=1cm,font=\small,line cap=round,line join=round]
			\definecolor{gridink}{HTML}{284E68}
			\definecolor{bodyone}{HTML}{AA761A}
			\definecolor{bodytwo}{HTML}{BD514C}
			\definecolor{bodythree}{HTML}{604978}
			\definecolor{gridSphereGold}{HTML}{E9A32D}
			\definecolor{gridSphereRed}{HTML}{E55750}
			\definecolor{gridSpherePurple}{HTML}{9C7AD8}
			\definecolor{gridPlanetGoldDark}{HTML}{8A5A12}
			\definecolor{gridPlanetGoldPale}{HTML}{FBE6B4}
			\definecolor{gridPlanetRedDark}{HTML}{7E231F}
			\definecolor{gridPlanetPurpleDark}{HTML}{4B2E83}
			\definecolor{gridPlanetPurplePale}{HTML}{DCCBF6}
			\newcommand{\gridPlanet}[3]{%
				\path #1 coordinate (gridPlanetCentre);
				\begin{scope}[shift={(gridPlanetCentre)}]
					\paintBodySurface{#2}{#3}%
				\end{scope}}
			\foreach \angle/\sign/\rayink in {31/-/gridnegative,-24/+/gridpositive}
			\draw[\rayink,dashed,-{Stealth[length=4pt]}]
			(0,0)--(\angle:3.10) node[right,text=gridink] {$k=\sign\gamma$};
			\draw[gridink!60,line width=.55pt] (0,0)--(19:2.65);
			\draw[bodyone,line width=1.05pt] plot[domain=-48:56,samples=48,variable=\t]
			({2.45*cos(\t)/(1+.35*cos(\t-50))},{2.45*sin(\t)/(1+.35*cos(\t-50))});
			\draw[bodytwo,line width=1.05pt] plot[domain=-48:56,samples=48,variable=\t]
			({3.10*cos(\t)/(1+.44*cos(\t-50))},{3.10*sin(\t)/(1+.44*cos(\t-50))});
			\foreach \p/\e/\ink/\r in {2.45/.35/gridSphereGold/3.36,3.10/.44/gridSphereRed/3.92}
			\gridPlanet{({\p*cos(19)/(1+\e*cos(19-50))},{\p*sin(19)/(1+\e*cos(19-50))})}{\ink}{\r}
			\node[below left,text=bodyone,inner sep=0pt,xshift=.9pt,yshift=-4.75pt]
			at ({2.45*cos(19)/(1+.35*cos(19-50))},{2.45*sin(19)/(1+.35*cos(19-50))}) {$x_1$};
			\node[above right,text=bodytwo,inner sep=2pt,yshift=2.7pt]
			at ({3.10*cos(19)/(1+.44*cos(19-50))},{3.10*sin(19)/(1+.44*cos(19-50))}) {$x_2$};
			\gridPlanet{(0,0)}{gridSpherePurple}{5.82}
			\path (0,0) node[below left,text=bodythree,inner sep=5pt] {$x_3$};
			\node[anchor=south west,inner sep=0pt,font=\sffamily\bfseries\large]
			at ([yshift=6pt]current bounding box.north west) {b};
		\end{tikzpicture}
		\caption{
			\textbf{a}, The five integer points on the parabolic curve  \((3k+1)^2+\alpha\ell=\beta\) for $\alpha=210$ and $\beta=11869$, numbered by increasing $\ell$. The first pair, $(k_1,\ell_1)=(-36,2)$, selects eclipse
			$N\ell_1+2k_1=2N-72$, counting from zero. Filled and open circles indicate negative and positive $k$, respectively. \textbf{b}, The dashed arrows illustrate the two reference directions for eclipses. The gold and red bodies lie on the solid line, illustrating an eclipse viewed from body~3 at $x_3$ in the case where $k \approx -\gamma$.}
		\label{fig:encounter-grid}
	\end{figure}

	To select these eclipses, we define an \emph{encounter grid}: a triple of numbers that selects a sequence of encounters of Bodies 1 and 2. The order of encounters matters because each deflection changes the calculations at the next encounter.
	The grid assigns encounter \(i\) a pair of integers \((k_i,\ell_i)\) that selects eclipse number \(N\ell_i+2k_i\), where $\ell$ is a block number and $k$ is the eclipse offset within the block (see Figure~\ref{fig:encounter-grid}). 
	The pairs \((k_i,\ell_i)\) are exactly the integer solutions of a parabola that determines where the two bodies actually meet: at all other eclipses, the bodies pass too far apart to affect each other significantly. The grid selects offsets $k_i$ near either $-\gamma$ or $+\gamma$, for a positive parameter $\gamma$, so eclipses occur near one of two directions as seen from body~3, depending on the sign of $k_i$. The two directions enable two types of gravitational deflection, which we use to encode logical operations.
	
	Along each direction, we take the distance from body~3 to orbit~1 minus the distance from body~3 to orbit~2. Let \(a\) tell us how far this difference is above or below a chosen reference value in case $k_i \approx \review{-}\gamma$, and let \(b\) do the same for the alternative where $k_i \approx \review{+}\gamma$. At an encounter, the mutual attraction bends the paths of the two bodies, changing $b$ to approximately $b+1/a$ if $k_i<0$, and $a$ to approximately $a-1/b$ if $k_i>0$. Between two selected encounters, bodies~1 and~2 pass each other more times (until their common period), and their mutual gravitational attraction during these passes changes $a$ and $b$, approximately by the same amount. We call this common change a \emph{shift}. 
	
	The reduction encodes each logical operation in the formula \(\Phi\) by a sequence of updates and shifts. 
	For each quantifier (either existential $\exists X$ or universal $\forall X$), we construct two sequences of encounters, one for each possible value of $X$ (0 or 1). We place copies of these sequences one after another, including modified copies that reverse their effects to first order, and insert additional encounters between them. Reversing certain effects allows unwanted changes in $a,b$ to approximately cancel. The order of encounters is chosen so that the resulting transformation of $a,b$ distinguishes whether both assignments yield true for $\forall X$, or whether at least one yields true for $\exists X$. 
    

    Applying this construction recursively over the formula yields an
exponentially long sequence of encounters. Rather than constructing
this sequence explicitly, we construct a polynomial-size Boolean
circuit that computes the required shift given the encounter index.
Using the Chinese remainder theorem, we choose the coefficients of the parabola associated with the encounter grid so that its integer solutions correspond exactly to the required encounters.
The initial conditions can thus be encoded and computed in time polynomial in the length of the formula.

	The final shift brings $a$ much closer to zero when $\Phi$ is true than when it is false. The resulting closer encounter produces a stronger deflection, leaving bodies~1 and~2 much farther apart at the target time in case $\Phi$ is true. The main difficulty in the analysis is to show that the deviations of the true values of $a$ and $b$ from those calculated using approximate formulas remain small enough over exponentially many encounters to preserve the above distinction.
	
	This describes a reduction from TQBF to the three-body problem: if one can approximate, even very coarsely, the distance between bodies~1 and~2 at the target time, then one can also decide the truth value of the Boolean formula $\Phi$. This shows that the three-body problem is as hard as TQBF. Since TQBF is as hard as any problem in PSPACE~\cite{sipser}, so is the three-body problem.

	
\subsection*{Discussion}

This paper shows that the three-body problem of predicting the future positions of three bodies interacting solely through Newtonian gravity is PSPACE-hard. This, to our knowledge,
provides the first computational hardness result for the three-body problem in the standard model of computation, where the initial values (masses, velocities, and positions) are given as input. It resolves the open question of whether there can be an efficient (polynomial-time) algorithm and in particular a closed form formula for the general three-body problem, under the fundamental assumption $\textnormal{P} \neq \textnormal{PSPACE}$ (if this assumption fails, in particular $\textnormal{P} = \textnormal{NP}$). Despite various signatures of complexity established over the centuries, such as non-integrability~\cite{poincare,tsygvintsev,yagasaki}, there could still have been an efficient algorithm, or even an efficiently computable closed form that, given a requested time, gives the positions of the bodies. The result rules this out in general, even for approximating the distance between two of the bodies within an exponentially large factor, and even when the three bodies move in a two-dimensional plane.

Newtonian gravity remains the basis for modelling many celestial systems~\cite{murray-dermott}.
The proof works with small bounded speeds and a fixed prediction time, but uses a ratio of the lightest mass to the heaviest mass that decreases with the input size (see Corollary~\ref{cor:physical-scales} in the Supplementary Information). The hard instances may therefore not be representative of real celestial systems. It remains open whether the same hardness can be proved with fixed masses, velocities, and positions, while only the time is given as input. It also remains open whether the corresponding decision problem is in PSPACE. 

The paper establishes a computational limit for the classical three-body problem studied since Newton.
	\part*{Methods}
	\addcontentsline{toc}{part}{Methods}

	\section*{Prior work}\label{subsec:related}
	\addcontentsline{toc}{section}{Prior work}
	
	To our knowledge, our work is the first computational hardness result for the three-body problem in the standard computational model, where the initial values are encoded as part of the input. We discuss the closest prior work below.
	
	Vasiliev and Pavlov studied the Sitnikov problem, in which a massless body moves along a line perpendicular to the orbital plane of two equal masses~\cite{sitnikov,alekseev,vasiliev-pavlov}. Their model supplies the digits of the real infinite-precision initial state using an oracle, unlike the standard model where numbers are encoded in the input. Using a counting argument, they show that predicting the state of the system at time $t$ can require reading a number of digits of the initial conditions proportional to time $t$~\cite{vasiliev-precision}. This does not give any bound in the standard model of computation without infinite-precision pathologies. 
	
	Reif and Tate studied a system of $N$ particles interacting through electrostatic repulsion. They proved that deciding whether a particle ever comes within a given distance of a specified position is $\mathrm{PSPACE}$-hard~\cite{reif-tate}, where $N$ grows with the input. In particular, their result does not show hardness for three or any constant number of particles. 

    Other works have studied different aspects of the three-body problem. Schiff and Siegelmann studied whether a body eventually escapes (its distance from the other bodies approaches infinity)~\cite{devaney,schiff}.
Stone and Leigh derived statistical predictions for chaotic, non-hierarchical three-body encounters~\cite{stone-leigh}. Their approach predicts distributions of outcomes and does not give answers to individual trajectories.

Efficient prediction has also been studied in restricted settings. Kawamura, Thies and Ziegler showed that a restricted version of the three-body problem, with one massless body and two on circular orbits, can be solved in polynomial time on average~\cite{average-gravity}. Hence, our result shows that the general problem is much harder in the worst case. Breen, Foley, Boekholt and Portegies Zwart used numerical trajectories to train a neural network to predict planar three-body motion over a bounded time interval~\cite{breen}.
Other related work on physical motion and computation includes billiard-ball motion~\cite{fredkin}, gravitational logic gates~\cite{svozil-gravity}, and models in which a moving particle simulates a Turing machine~\cite{moore,tao-potential,miranda-ramos}.

\section*{Preliminaries}\label{sec:prelim}
	\topic{Notations}
	Write $\mathbb N=\{0,1,\ldots\}$, and let $\mathbb Z$, $\Q$ and $\R$ denote the sets of integers, rationals and reals, respectively. For a set of numbers $S$ and real number $a$, write $S_{>a}=\{s\in S:s>a\}$ and $S_{\ge a}=\{s\in S:s\ge a\}$. For $k\in\mathbb N$, let $\{0,1\}^k$ be the set of binary strings of length $k$, and $\{0,1\}^*=\bigcup_{k\in\mathbb N}\{0,1\}^k$. For a statement $P$, the bit $[P]$ is $1$ if $P$ holds and $0$ otherwise. For a three-body instance $I$ and a Boolean formula $\Phi$, let $|I|$ and $|\Phi|$ denote the lengths of their binary encodings, respectively.
	
	\hypertarget{integer-encoding}{}\topic{Encoding}
	A \emph{dyadic rational} has the form $a/2^k$ for $a\in\mathbb Z$ and $k\in\mathbb N$.
	For $k\in\mathbb N$, write $1^k$ for a string of $k$ ones. Encode a rational by its reduced numerator and positive denominator, a vector by its coordinates in order, and a fixed-arity tuple by concatenation. When $u$ denotes an encoded input or output, $|u|$ is its length in bits.
	
	\subsubsection*{Complexity classes}
	Let \(M\) be any deterministic Turing machine that halts on every binary input. Let $M(u)$ be $1$ if $M$ accepts $u$ and $0$ if it rejects $u$, and set $L(M)=\{u\in\{0,1\}^*:M(u)=1\}$.
	For $k\in\mathbb N$, let $t_M(k)$ be the maximum, over $u\in\{0,1\}^k$, of the number of transitions before $M$ halts on $u$. The languages decidable in deterministic polynomial time form the class
	\begin{equation}\label{eq:P}
		\mathrm P=\{L(M):\exists c\in\mathbb N\ \forall k\in\mathbb N,\ t_M(k)\le(k+2)^c\}.
	\end{equation}
	A {\em work tape} is a tape that \(M\) uses for storage, separate from its input tape. For \(k\in\mathbb N\), let \(s_M(k)\) be the maximum number of distinct work tape cells that \(M\) visits on any input of length \(k\). The languages decidable in deterministic polynomial space form the class
	\begin{equation}\label{eq:PSPACE}
		\mathrm{PSPACE}=\{L(M):\exists c\in\mathbb N\ \forall k\in\mathbb N,\ s_M(k)\le(k+2)^c\}.
	\end{equation}
	A language $A\subseteq\{0,1\}^*$ belongs to the class $\mathrm{NP}$ if and only if there exist a nondeterministic Turing machine and an integer $c\ge1$ such that, on every input $u\in\{0,1\}^*$, each branch halts within $(|u|+2)^c$ transitions and $u\in A$ exactly when at least one branch accepts.
	A \emph{polynomial-time map} is computed by a deterministic machine in time polynomial in the input length. For languages $A,B\subseteq\{0,1\}^*$, a \emph{polynomial-time many-one reduction} from $A$ to $B$ is such a map $F:\{0,1\}^*\to\{0,1\}^*$ with $[u\in A]=[F(u)\in B]$ for every $u\in\{0,1\}^*$.

Our proof uses only one prediction time for the three-body instance. 
    
	\topic{Hardness with one prediction}
	For each promised three-body instance $I=\bigl((m_i,x_i^0,v_i^0)_{i=1}^{3},t_\ast\bigr)$, write $x_i(t)\in\R^2$ for the position of body $i\in\{1,2,3\}$ at time $t\in[0,t_\ast]$ as in Definition~\ref{def:body}. Fix a function $f:\mathbb N\to[1,\infty)$. 
	Approximating $\left\lVert x_1(t_\ast)-x_2(t_\ast)\right\rVert_2$ within factor $f$ is
	\emph{$\mathrm{PSPACE}$-hard with one prediction} if, for every language
	$A\in\mathrm{PSPACE}$, there exists a polynomial-time map sending each
	$u\in\{0,1\}^*$ to a promised three-body instance $I=\bigl((m_i,x_i^0,v_i^0)_{i=1}^{3},t_\ast\bigr)$ and a threshold $r\in\mathbb Q$
	such that every $f(|I|)$-approximation $y$ to $\left\lVert x_1(t_\ast)-x_2(t_\ast)\right\rVert_2$
	satisfies $[u\in A]=[y>r]$.
	
	\subsubsection*{The TQBF problem}
	
	\topic{Logic notations}
	The bits $0$ and $1$ mean false and true, respectively. The symbols $\neg,\land,\lor$ mean “not,” “and,” and “or.” The quantifiers $\exists X_j$ and $\forall X_j$ mean “for at least one value of $X_j$” and “for both values of $X_j$.”
	An \emph{assignment} $\sigma:\mathbb N\to\{0,1\}$ gives variable $X_j$ the value $\sigma(j)$. For $b\in\{0,1\}$, the assignment $\sigma[j\mapsto b]$ takes value $b$ at $j$ and $\sigma(k)$ at every $k\ne j$. Write $V_\sigma(\varphi)$ for the truth value of formula $\varphi$ under $\sigma$.
	A formula $\Phi$ is encoded as a binary string (see Supplementary Information).

	\begin{definition}\label{def:qbf}
		A \emph{quantified Boolean formula} is built recursively in finitely many steps. For the base case, each bit $b\in\{0,1\}$ and each variable $X_j$ with $j\in\mathbb N$ is a formula. From formulas $\varphi,\psi$ one may form $\neg\varphi$, $(\varphi\land\psi)$, $(\varphi\lor\psi)$, $\exists X_j\,\varphi$, or $\forall X_j\,\varphi$.
		For $j\in\mathbb N$, an occurrence of $X_j$ as a variable is \emph{bound} if it lies in the body $\psi$ of a quantifier $\exists X_j\,\psi$ or $\forall X_j\,\psi$. The innermost such quantifier binds that occurrence and supplies its value. An occurrence with no such quantifier is \emph{free}. A formula is \emph{closed} if every variable occurrence lies in the body of a quantifier with the same index. For example, $\exists X_0\,(X_0\lor X_1)$ has a free occurrence of $X_1$, while $\exists X_0\,\forall X_1\,(X_0\lor X_1)$ is closed.
		
		For each assignment $\sigma$, define the truth value
		$V_\sigma(\varphi)\in\{0,1\}$ recursively. For formulas $\varphi,\psi$, a bit $b \in\{0,1\}$, and $j\in\mathbb N$ define
		\begin{equation}\label{eq:qbf}
			\begin{aligned}
				V_\sigma(b) &= b,\\
				V_\sigma(X_j) &= \sigma(j),\\
				V_\sigma(\neg\varphi) &= 1-V_\sigma(\varphi),\\
				V_\sigma(\varphi\land\psi) &= \min\{V_\sigma(\varphi),V_\sigma(\psi)\},\\
				V_\sigma(\varphi\lor\psi) &= \max\{V_\sigma(\varphi),V_\sigma(\psi)\},\\
				V_\sigma(\exists X_j\,\varphi) &= \max_{b\in\{0,1\}} V_{\sigma[j\mapsto b]}(\varphi),\\
				V_\sigma(\forall X_j\,\varphi) &= \min_{b\in\{0,1\}} V_{\sigma[j\mapsto b]}(\varphi).
			\end{aligned}
		\end{equation}
		For closed formula $\Phi$, set $V(\Phi)=V_\sigma(\Phi)$ with $\sigma(j)=0$ for all $j\in\mathbb N$.
		The language $\TQ$ consists of the binary encodings of closed formulas $\Phi$ with $V(\Phi)=1$~\cite[Sec.~4.1]{chockler-halpern}.
	\end{definition}
	The following is a classical result in complexity theory~\cite[Thm.~8.9]{sipser}. 
    \setcounter{section}{1}
	\begin{lemma}\label{lm:tqbf-complete}
		$\TQ\in\mathrm{PSPACE}$ and every $A\in\mathrm{PSPACE}$ has a polynomial-time many-one reduction to $\TQ$.
	\end{lemma}
	\section*{The reduction}\label{sec:reduction}
	This section describes the high level structure and states the two main lemmas of the reduction from TQBF to the three-body problem. 
	Figure~\ref{fig:flow} gives a schematic view of the output of this reduction.
	The \hyperref[methods:theorem-proof]{proof of Theorem~\ref*{th:main}} follows the second lemma. The proofs of the lemmas, which require many technical details, are given fully in the Supplementary Information. 
    \setcounter{figure}{0}
\renewcommand{\thefigure}{\arabic{figure}}
\renewcommand{\figurename}{Extended Data Fig.}
\renewcommand{\theHfigure}{ED.\arabic{figure}}
	\begin{figure}[H]
		\centering
		\begin{tikzpicture}[
			node distance=2.5mm,
			stage/.style={draw=black!38,rounded corners=2pt,fill=black!2,minimum height=6mm,minimum width=93mm,inner xsep=6pt,inner ysep=2pt,align=center},
			edge/.style={-{Stealth[length=1.8mm]},semithick,draw=black!70}]
			\node[stage] (formula) {Closed formula $\Phi$};
			\node[stage,below=of formula] (input) {$I_{\rm grid}=(1^n0,\Phi,m,\lambda)$};
			\node[stage,below=of input] (grid) {$(\alpha,\beta,\gamma)=T_{\rm grid}(I_{\rm grid})$};
			\node[stage,below=of grid] (launch) {$I=T_{\rm return}(I_{\rm grid},\alpha,\beta,\gamma)=\bigl((m_i,x_i^0,v_i^0)_{i=1}^{3},t_\ast\bigr)$};
			\node[stage,below=of launch] (prediction) {Obtain a $2^{|I|^{1/5}}$-approximation $y$ to $\lVert x_1(t_\ast)-x_2(t_\ast)\rVert_2$};
			\node[stage,below=of prediction] (decision) {$V(\Phi)=1\ \Longleftrightarrow\ y>1$};
			\draw[edge] (formula) -- (input);
			\draw[edge] (input) -- (grid);
			\draw[edge] (grid) -- (launch);
			\draw[edge] (launch) -- (prediction);
			\draw[edge] (prediction) -- (decision);
		\end{tikzpicture}
		\caption{\textbf{From a formula to a distance comparison between bodies.} The grid determines the launch and the target time $t_\ast$. Comparing the resulting approximation $y$ with $1$ gives the truth value of the formula $\Phi$.}
		\label{fig:flow}
	\end{figure}
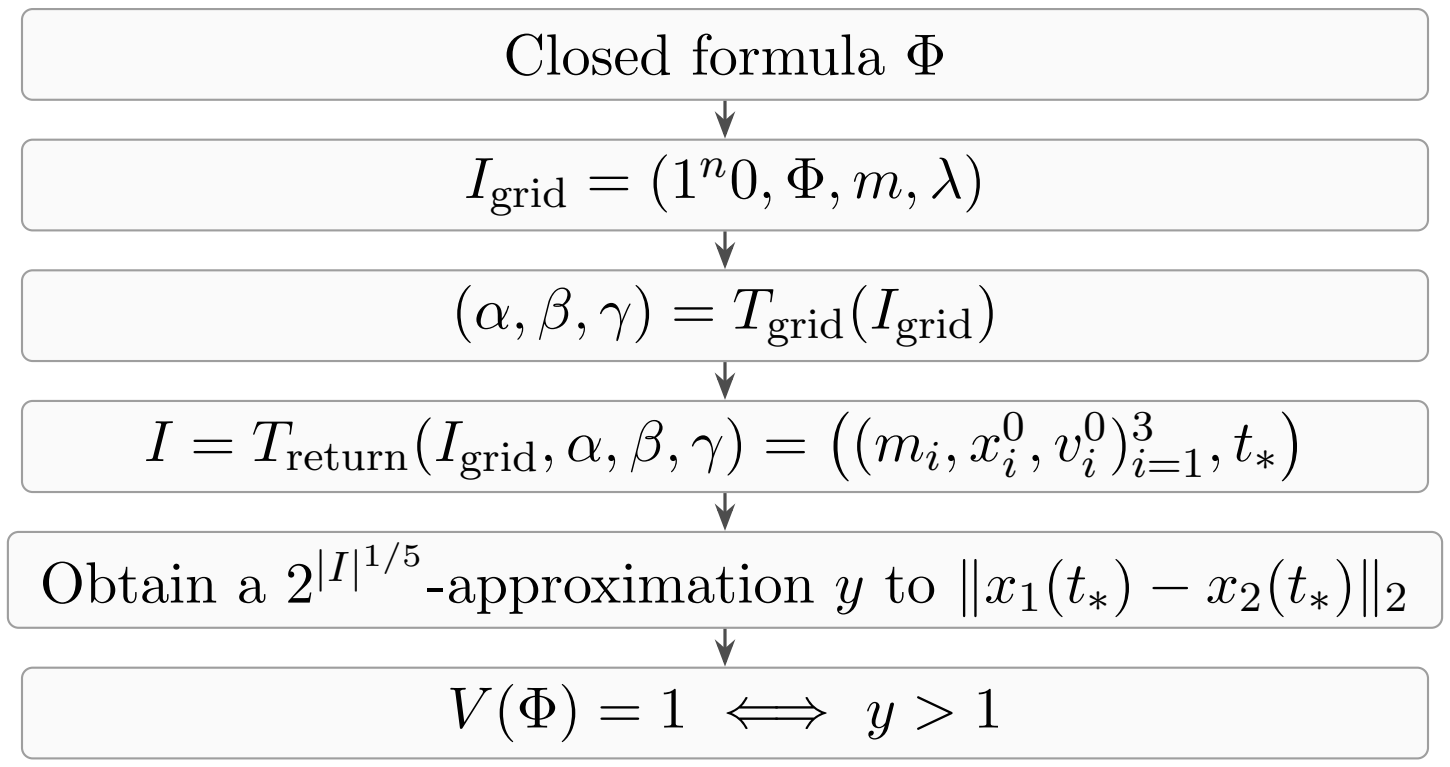
	Throughout this section, fix a closed quantified Boolean formula $\Phi$ and an integer $m\ge1$ which will denote in the reduction the length of a string that encodes $\Phi$. Fix $n_0 \ge 3120$ as a sufficiently large constant and set $n(\Phi)=\max\{|\Phi|,n_0\}$, which enables a unified proof for all input sizes. Throughout the technical sections, we explicitly give the dependence on $\Phi$ and $m$ when defining new variables, and omit these arguments thereafter for brevity.   
	
	\subsection*{The encounter grid}\label{subsec:encounter-grid}
	We now define formally the first part of the reduction, the encounter grid described in Technical overview.
	Specifically, we call a triple of numbers $(\alpha,\beta,\gamma)$ a \emph{grid} because it selects encounters among the integer points $(k,\ell)\in\mathbb Z^2$, where $\ell$ is a block number and $k$ is the eclipse offset within the block (see Technical overview). The pairs \((k_i,\ell_i)\) are exactly the integer solutions of a parabola that determines where the two bodies actually meet: at all other eclipses the bodies pass too far apart to affect each other significantly.
	The following defines the grid formally. 
	
	Let $\theta$ be the unique real value in $(1,11/10)$ satisfying
	\begin{equation}\label{eq:block-parameter}
		6(\theta-1)(\theta+1)^3=\theta^2.
	\end{equation}
	
	Fix a vector $\zeta=(\zeta_1,\ldots,\zeta_{4m+1})\in\R^{4m+1}$. Intuitively, for encounter $i$, the entry $\zeta_i$ is the total amount the preceding shifts add to each of the two gaps $a,b$ as described in Technical overview. 
	The final shift, added before encounter $4m+1$, is the dyadic number
	\begin{equation}\label{eq:lambda}
		\lambda(\Phi)=2^{-14n}\left\lfloor 2^{14n}-(1+1/\theta)^2\,2^{7n}+2^{2n}\right\rfloor.
	\end{equation}
	
	For the given parameter $m$, the {\em grid input} is
	$
	I_{\rm grid}(\Phi,m)=\bigl(1^{n}0,\,\Phi,\,m,\,\lambda\bigr).
	$
	For technical reasons, the unary prefix $1^n0$ ensures the input is at least $n+1$ bits long, so time polynomial in $n$ is polynomial in the grid input length. 
	
	We give below the requirements from the grid. Intuitively, we require that the grid selects the correct encounters (see Technical overview) and that in each encounter $i$ the true shift of the grid is not too far away from the shift parameter $\zeta_i$ associated with this encounter. Specifically, for positive integers $\alpha,\beta \in \mathbb{Z}_{>0}$, the $4m+1$ encounter pairs $(k_i,\ell_i)\in\mathbb Z^2$ must be exactly the set of integer solutions to the following parabola in a given range: 
	\begin{equation}\label{eq:grid1}
		\{(k_i,\ell_i):1\le i\le4m+1\}
		=\{(k,\ell)\in\mathbb Z^2:(3k+1)^2+\alpha\ell=\beta,\ 0\le\ell\le\beta/\alpha\}.
	\end{equation}
	Furthermore, for $\gamma\in\Q_{>0}$, we require the following technical measure of accuracy at encounter $i$, used in the proof of \review{Claim~\ref{cl:return-clock}} in the Supplementary Information:
	\begin{equation}\label{eq:grid2}
		\left|2^{21n}(m+1)\bigl(\sqrt{1+\theta}+\sqrt{1+1/\theta}\bigr)
		\left(1-\left(\frac{3k_i+1}{3\gamma}\right)^2\right)-\zeta_i\right|\le 2^{-14n}.
	\end{equation}
	This encounter pair specifies where the encounter would occur. 
	Based on the properties established in~\eqref{eq:grid1} and~\eqref{eq:grid2}, we now give the formal definition of the grid. 
	
	\begin{definition}\label{def:grid}
		Fix a closed formula $\Phi$, an integer $m\ge1$, and $\zeta\in\R^{4m+1}$. Let $n=n(\Phi)$ and $I_{\rm grid}=(1^n0,\Phi,m,\lambda)$ with $\lambda$ from~\eqref{eq:lambda}. A triple $(\alpha,\beta,\gamma)\in\mathbb Z_{>0}^2\times\Q$ is a \emph{grid} for $I_{\rm grid}$ and $\zeta$ if there exist integer pairs $(k_i,\ell_i)$, $1\le i\le4m+1$, satisfying all four conditions.
		\begin{enumerate}
			\item $2^{21n}<\gamma<\alpha$.
			\item The pairs satisfy~\eqref{eq:grid1} and $1<\ell_1<\cdots<\ell_{4m+1}<\beta/\alpha-2$.
			\item $k_i<0$ if and only if $i$ is odd, for every $1\le i\le4m+1$. 
			\item Inequality~\eqref{eq:grid2} holds for every $1\le i\le4m+1$.
		\end{enumerate}
	\end{definition}


	We summarize in the next lemma the essential properties in the first part of the reduction, starting from a boolean formula $\Phi$ and obtaining a grid. We can compute the grid and any of its $4m+1$ encounter pairs in polynomial time. Exactly $i-1$ pairs have a smaller $\ell$ than $\ell_i$, so we can find encounter $i$ without listing the earlier ones. The signs of $k_i$ alternate, starting negative, and the shift at encounter $i$ is within $2^{-14n}$ of $\zeta_i$. Formally,
	
	\begin{lemma}\label{est:grid}
		There exist polynomial-time maps $T_{\rm len},T_\zeta,T_{\rm grid},T_{\rm pair}$
		such that, for every closed quantified Boolean formula $\Phi$, taking
		$m=T_{\rm len}(\Phi)\in\mathbb Z_{\ge1}$, the following hold.
		\begin{enumerate}
			\item The triple
			$\bigl(\alpha(\Phi,m),\beta(\Phi,m),\gamma(\Phi,m)\bigr)
			=T_{\rm grid}(I_{\rm grid})\in\mathbb Z_{>0}^2\times\Q
			$
			is a grid for $I_{\rm grid}$ and the vector $(\zeta_i)_{i=1}^{4m+1}$, where $\zeta_i \in \mathbb{R}$ is encoded by $T_\zeta(I_{\rm grid},i)$, for $1\leq i \leq 4m+1$.
			\item For each $i\in\{1,\ldots,4m+1\}$, the pair
			$
			\bigl(k_i(\Phi,m),\ell_i(\Phi,m)\bigr)
			=T_{\rm pair}(I_{\rm grid},i)\in\mathbb Z^2
			$
			satisfies:
			\begin{itemize}
				\item $(3k_i+1)^2+\alpha\ell_i=\beta$ and $0\le\ell_i\le\beta/\alpha$.
				\item $\bigl|\{(k,\ell)\in\mathbb Z^2:(3k+1)^2+\alpha\ell=\beta,\
				0\le\ell<\ell_i\}\bigr|=i-1$.
			\end{itemize}
		\end{enumerate}
	\end{lemma}
	
	
		
	
	\subsection*{From the grid to a three-body instance}\label{sec:return}
	
	We now use the grid computed in the above lemma to choose the initial positions, velocities, masses and target time. This part is the more complicated part of the reduction, as it needs to estimate the errors between our proxy computation and the true trajectories (see Technical overview) across exponentially many encounters between the bodies. 
	
	The input describing the launch data (masses $m_i$, positions $x^0_i$, and velocities $v^0_i$) must track the steps of computing the formula $\Phi$ accurately enough for the first coordinate $a$ at the final encounter to distinguish if $\Phi$ is true or false. Then, the last encounter changes the orbital period of body~1 and thus how far apart bodies~1 and~2 are at the target time $t_\ast$. Fix a closed formula $\Phi$ and an integer $m\review{=T_{\rm len}(\Phi)}\ge1$. Use $n=n(\Phi)$, $I_{\rm grid}=(1^n0,\Phi,m,\lambda)$ and $(\alpha,\beta,\gamma)=T_{\rm grid}(I_{\rm grid})$ given above.
	
	\begin{samepage}\begin{lemma}\label{est:return}
			There exist constants $c_0,c_1>0$ and a polynomial-time map $T_{\rm return}$
			such that, for every closed formula $\Phi$,
			$T_{\rm return}(I_{\rm grid},\alpha,\beta,\gamma)
			=\bigl((m_i,x_i^0,v_i^0)_{i=1}^3,t_\ast\bigr)$
			is a promised instance of $O(n^4\log_2^2(2n))$ bits whose trajectories $x_1,x_2,x_3$ under~\eqref{eq:motion}
			satisfy, 
			\begin{itemize}
				\item $V(\Phi)=0 \implies \|x_1(t_\ast)-x_2(t_\ast)\|_2\le c_0\,2^{-2n}$,
				\item $V(\Phi)=1 \implies \|x_1(t_\ast)-x_2(t_\ast)\|_2\ge c_1\,2^{3n}$.
			\end{itemize}
	\end{lemma}\end{samepage}
	
	Deciding whether the distance at the target time is larger or smaller than $1$ distinguishes the two cases of Lemma~\ref{est:return}. This gives the proof of our main result. 
	\phantomsection\label{methods:theorem-proof}
	\newtheorem*{mainrestatement}{Theorem~\ref*{th:main}}
	\begin{mainrestatement}
		The following problem is $\mathrm{PSPACE}$-\textnormal{hard}. Given a promised three-body instance \mbox{$I=\bigl((m_i,x_i^0,v_i^0)_{i=1}^{3},t_\ast\bigr)$}, output a $2^{|I|^{1/5}}$-approximation to $\left\lVert x_1(t_\ast)-x_2(t_\ast)\right\rVert_2$.
	\end{mainrestatement}
	\begin{proof}[Proof of Theorem~\ref{th:main}]
		 Since $\TQ$ is $\mathrm{PSPACE}$-hard (Lemma~\ref{lm:tqbf-complete}), our goal is to reduce TQBF to the three-body problem. Consider some closed quantified Boolean formula $\Phi$.
		The final shift $\lambda(\Phi)$ of~\eqref{eq:lambda} can be computed exactly in polynomial time (Supplementary Information, Claim~\ref{cl:lambda-computation}).
		With $\lambda$ from Claim~\ref{cl:lambda-computation}, set $m=T_{\rm len}(\Phi)$, $I_{\rm grid}=(1^n0,\Phi,m,\lambda)$ and $(\alpha,\beta,\gamma)=T_{\rm grid}(I_{\rm grid})$. Lemmas~\ref{est:grid} and~\ref{est:return} give the promised instance
		\begin{equation}\label{eq:construct-instance}
			I=T_{\rm return}(I_{\rm grid},\alpha,\beta,\gamma)
		\end{equation}
		in time polynomial in $n=O(|\Phi|)$. By Lemma~\ref{est:return}, $|I|/n^5=O(\log_2^2(2n)/n)\to0$. Since $n_0$ is sufficiently large, $|I|\le n^5$ for all $n\ge n_0$. Thus $|I|^{1/5}\le n$. For any $2^{|I|^{1/5}}$-approximation $y$, equation~\eqref{eq:approx} and the bounds $c_0=8$, $c_1=26$ in the quantitative form of Lemma~\ref{est:return} (Appendix~\ref{app:return-proof}) give for a false formula
		\begin{align}
			V(\Phi)=0&\implies y\le 2^{|I|^{1/5}}\,8\cdot2^{-2n}\le 8\cdot2^{-n}\le 1/2<1,\notag\\
			\shortintertext{and a true formula,}
			V(\Phi)=1&\implies y\ge 2^{-|I|^{1/5}}\,26\cdot2^{3n}\ge 26\cdot2^{2n}>1 .\label{eq:supp-main-threshold}
		\end{align}
		The two implications give $[y>1]=V(\Phi)$. Hence, by Lemma~\ref{lm:tqbf-complete}, Theorem~\ref{th:main} follows. 
	\end{proof}

\topic{Formal verification}
Theorem~\ref{th:main} and Corollaries~\ref{cor:physical-scales} 
and~\ref{cor:average} in the Supplementary Information were 
formally proved using the Lean proof assistant (Lean 4.36.0 
and Mathlib 4.36.0)~\cite{lean}. The proofs were checked by the Lean kernel 
and independently by Nanoda, an independent implementation of 
the Lean kernel. The verification uses only the standard Lean 
axioms, with no additional axioms or unproved assumptions. The Supplementary Software includes the formal 
statements, proofs, verification script and instructions 
for reproducing the verification. The authors ran the verification and confirmed that all checks passed.

	\topic{Use of artificial intelligence}
	We developed the result through repeated interactions with OpenAI's GPT-6.2 Astra. This required many attempts with various prompts that initially obtained much weaker results, both in terms of the complexity class and in terms of the approximation ratio, until reaching the current statement of Theorem~\ref{th:main}. We then used the same model to state formally in Lean the theorem and prove it in Lean. The proofs in the supplementary material are written using GPT-6.2 Astra and Claude Fable 5.2.

	\topic{Code availability}
 The Supplementary Software archive (\texttt{ThreeBodyLean-release.zip})
contains the Lean sources, the pinned dependency versions and the
verification script. The software is also available on GitHub
(\url{https://github.com/ilanda97/ThreeBodyLean}) and archived on
Zenodo (\url{https://doi.org/10.5281/zenodo.25502240}).
    
	\paragraph{Funding.} IDA is supported by grant NSF DMS-2031883 and Vannevar Bush Faculty Fellowship ONR-N00014-20-1-2826 (PI Mossel). EM is partially supported by NSF DMS-2031883, Vannevar Bush Faculty Fellowship ONR-N00014-20-1-2826, MURI N000142412742, and a Simons Investigator Award.

\paragraph{AI Training.} The authors do not authorize AI training on this paper.


\begingroup
\pdfcompresslevel=0\relax
\newcommand{\drawBodyMesh}[2]{%
  \immediate\pdfobj useobjnum #1 stream attr {%
    /ShadingType 5 /ColorSpace /DeviceRGB /VerticesPerRow 180
    /BitsPerCoordinate 8 /BitsPerComponent 8
    /Decode [0 72 0 72 0 1 0 1 0 1] /Filter /ASCIIHexDecode
  }{#2>}%
}
\drawBodyMesh{\goldMesh}{%
000083662E0200836933030080622A04007B571D05007E5E2507007C5D2408007D612C0A007D67360C007D6B3F0D007B67390E007D6F471000786539
1100755E2E130072592814007158271500715B2E17006648181900512F0D1900512F0D1B0051300E1C005738111E00583B1220005137112100553B13
2200563E1423004E331025004A2E0E26004A2F0E2800492D0D2A00472B0C2B0042260A2C0044280B2D00472C0D2F00543C153100482D0D3100482D0D
3300492E0D3500492F0E360055411B38005645213900523B163A005644213C004B32103D003D20083F0056421E4000553F1941004A300E43003F2309
45005037114600452A0C47004A300E49004B310E4A004D340F4B004F36104D003F23094F00482E0D5000492E0D5100482D0D520051391254004B310E
55004D330F57005540195800543F1B5A005038125B0055411C5D004C320F5E004C320F5F0055401B61005746236200533C16640056431F6500574827
6700584C2D6800584C2D6A00594E326B0055411B6C00513C186E00533C146F00553F187000564420720056431E730055401A7500574928760055421C
780055411B7900533D177A00513A137C00533D157D00523B137F00533E188100564420820055431F8300543D158500533B138600543E188700533C14
89005747258B0055411B8B0055411B8D005644218F0056431F8F0056431F910055421D9300564521940056431F9600533C149700543C139800564421
9A004B310E9B00523A129C00533B139E005037119F00513911A1003C1F07A3003B1E07A4003F2209A60041250AA60041250AA800543D15AA00564420
AB0055401AAD00513912AE004F3610AF00462B0CB1004B310EB200523C17B40055411CB50056431EB700543E17B800574725B900574827BA0055411B
BC00564522BE0055401BBF00554019C000574624C20056431EC300503712C400533C14C600543E16C8004D3410C900533D16CA0055411BCC00513812
CD0056431FCF00564420D00056431FD100543E17D300543E16D400574725D600513912D70055411CD8004F3610DA003F2309DB003F2209DD0041250A
DE0042260AE000402409E100402309E2004D340FE40055401AE500584C2DE600564420E800533B13EA00492E0DEB00462B0CEC004A300EED0043270B
EF00452A0CF10041250AF20042260AF30043270BF50043280BF600402409F80045290CF900462B0CFA0042270AFC00503711FE00482E0DFF00472C0C
0001846830020283662E0301836833040180612905017B571D07017E622B08027E612B0A027D632F0C027D68380D017D6C420E017B67390F027B6638
11027B6B421202776133140172582715027259281601715C2F190266471619026647161B01593A111D015B3D131E025B3D131F01573B122102533812
22025137112302553C1325014D320F2701492E0E28014A2F0E2902492E0D2B0145290C2C01482C0D2D02482C0D2F024C310F31014D330F32024A300E
34024A2F0E350144290B3602492F0E380155411B39025645223B01584C2E3C015544213D013F22093E023D2008400256421E4102553F194301452A0C
4501523B144601492F0E47014B310E49024D34104A014D340F4C01492F0E4D0142270A4E023F22095001462B0C51014B310E53024F361154014E3510
55024D3410570155411B59024D35115A014E35105B0155411B5D02523A125E024C320F6002584A296101574826620155411B630155401A6501564421
6702584C2E6801584A296A01594D306B0156431F6C0254411E6D01482F1070014B33127002482F0D7201482E0F74014E36117501503A167601513E1A
780150391379014D35107A01513B167C024C330F7D024B34117F02442A0C800248300D81024B320E83024C330F85014D3612860249300E87024B3310
8802482F0E8A0153401C8C01533F1A8D02513C168E0155442290015748279101564420930156452294024F39159601543F189702513A1399024B310F
99024B310F9B015038119D014F36119F01523A12A001472D0DA10242260AA3013B1E07A40143270BA5013D2008A702513912A80155411BAA0255411C
AB01574725AC0155421DAE02472C0DAF024E3510B1024D3411B20155411CB301513912B502533D15B602523B13B801574827B90255401ABB02564420
BC02574725BD01574724BE01523B14C001584B2CC10155421CC40155411BC50155401AC601564420C8014F3611C90255401ACA0155401BCC0256431F
CD0255411CCE0255401AD00155421DD102543E17D301564623D402533C14D601543F19D701523B13D90142260ADA013D1F08DB0243280BDC02402309
DE02472C0CE001402309E1024F3711E301543E17E401574826E60155411BE7024B310FE8024C320FE9014A300EEB02472C0DEC01462B0CEE0144280B
F00241250AF10243280BF20143270AF40241250AF5023F2209F702452A0CF80243270BF90143270BFA01462B0CFC01503711FD01482E0DFF02543D15
00037F5A1D0103836225030383662E0403846934060380612908027E612B09037E612A0A037C5B210C037C622E0D037D68390E037C65350F037D6C41
11037C6E471303765F301402755F3215037560331703715A2B1903684A1A1A036141141B0352300D1D03593A121E035637111F03583B122102533812
22035136112403563D1325024B300F26034B300F28034C310F2A03492D0D2B034B300E2C03472B0C2E0344270B2F03472C0D31024C320F32034D3410
34034F36103503462B0C360343270B37034E3611390355421D3A035746233C035747263D035645233F03482D0D400256421E4103543D154303472C0C
450342260A4603523B144703482D0D48024A300E4A034C330F4B034F36104D03472D0D4F0341250A5003482E0D5103482D0D5203492F0E54034E3410
55034B320F5703533C17580355401A5A024C320F5B03533C155C0355421D5E024C320F60035747256103584B2D62025645226303533C146503564624
6603574C30680257492869035446276B03523F1B6C035446266D0352411E6F034E381471034F381372034D371374034E39167503483110760343290C
78034D371479034B34127B034C350F7C024C330F7E034D37127F033F240981033D2208820342280A83024C330F840342270A850342270A87033E2308
88033E23088B03442B0B8B03442B0B8D03462D0C8E034B3512900341260A9203462D0E9203462D0E94034D35119503483010970353401D9803554728
9A035038129B02533C149C03523A149E035139119F03503811A10342260AA3033E2108A4033D2008A50343270BA6034E3510A803574624A903564420
AB03564522AD034D3410AE03462B0CAF024E3510B003492F0EB2034F3711B40355421DB502533D15B703574725B803564421B90355421DBB03574724
BC03574725BD03533B14BF03584B2BC00355421DC203503811C30356421DC40355401AC603513811C703513812C903543E19CA034B3210CC0256431F
CD0356431FCF0256421ED00355401AD103543E16D303543D15D403513912D50355411BD70343270BD8033F2309DA03462B0CDB0345290BDD03492E0D
DE033F2309E0034F3610E103503711E303574624E40355411CE503533C13E7034E3510E803482E0DEA03482D0DEB0344290BEC03452A0CEE0341240A
F00241250AF10341250AF203402409F403402309F50344280BF70343280BF803462B0CFA03503811FB02503811FC02482E0DFE03543D15FF03513811
00047E591D01047F5A1D0304846831040483662E0604836833070480612908047B571C0A047E612A0C047E64300D057E64300E047D673810047D6A3E
11047A653612047C6D45140579663A1505765E2E1605766235180471592A1904715E331B056748181D05512F0D1E045535101F045637112104583C13
220452361124055136112505563D1427044D320F28044B300F2904492D0D2B044A2F0E2C044B300E2D0445290C2F05472C0D3005472C0D3205543E17
33044C320F3405482E0D3704462B0C3804543F1A3904553F193A0456431E3C045643203D04584B2D3F0540230940044F37114205543D1543044A300E
45043F2309460542260A47044D34104804482E0D4A044D330F4C044E35104D04492F0E4E0441250A5004492E0D5104462B0C53044B310F54044C320F
55044F361057044B320F580455411B5A044F35105B044D34105D04543E165E044D330F600455411C61045545236204533F1B6405462E0F6504513C17
6704503B16680541270A6A054932106B044F3B186C04513F1D6E054D38156F04472E0D71044F3A1572044D371273044D37147504503D1B7604524323
78054B351379045242227B045242227C0548300E7D04452C0D7F044E3813800449320F82044B330F83054F3B18840449310E8604452C0C8804442A0B
8804442A0B8A044C36118C044B330F8D0443290B8E0441270A90054F3D1C91054E3B1A9304452C0C9404462D0C9604442A0B9704452B0C9905452C0C
9A04452B0C9B04472E0D9D044D37169E04472D0D9F054E3711A1043F2309A2043B1E07A4043C1F08A6044D3410A70455401AA804574624AA04574725
AB05543E18AC04503711AD04492F0EAF044B310EB104533D16B204533D17B304564523B505543F18B604564521B80556431EB904574624BB04574624
BC0455411CBE04574624BF04564522C104503812C204543D16C304554019C5054E3510C6044E3510C704543F19C9044A300FCA0454401CCC0456421D
CD0455421DCF04553F18D004543D14D204553F18D305533B13D40455401BD604462C0CD704402309D8043D2008DA0441250ADC044B320FDD04402409
DF05503811E004503811E105584B2DE205564420E405513811E5044C320FE705482E0DE904492E0DEA04462B0CEB0444290BED05402409EE04402309
EF0444280BF00441250AF204402409F40443270BF50444290BF704452A0CF804503811F904513811FB04472C0CFC05543D15FD04543D15FF053F2209
0006886C34010686672C03067E591D04058468310506846831070684693409057B571C0A067A571C0C067E60290C067E60290E057D633010067C6432
11067B643313067B693D14067C6D441505765E2E1705745F32190571592A1A06715B2D1B056748181C066547181E0653310E1F05502F0D2105573A12
2205573B1223055439122505563D142606553C1328054D320F29055137112B0646290C2C06482D0D2D064B300E2F05472C0D300644270B3206503712
34064D330F3506492F0E3605492E0D370542260A390555411B3A0555411B3C05523C173D065543203F064C331140063D2008420656421E4306553F19
44064A2F0E460640230947064C320F4906492F0D4A064B310E4B064D340F4C064C330F4E05462B0C50063E22085106492F0E53064A300E5405503811
550550371156064C320F5805543D165A06472D0E5B0643280B5D064A310F5E064D36115F064A331061064A320F62064A320E6405462E0F650541270C
67064A320E680641270A690649310E6B0640260A6C054026096E064C35106F064D371371064E381472054F3C1973064E3B187505472F0D76064E3B19
77064A33107906452C0C7A06452D0C7C0548300E7E064E3C1A7F064F3C18800548300F8105432A0C830648300D85054C361186064D37118806503F1E
8906503E1B8A054F3B188C064E39148D064D37118E054E3A1790054F3D1C9106503D1A9206503D1A9405462D0C9606513F1E9705462D0C9806503C18
9A06513F1D9B054E38159C06513D199E05503A139F054E3711A106503B16A2064F3912A40653411FA605523A13A70555421DA805564420AA06564522
AB064F3711AC064A300EAE064D330FAF06482D0DB00654401CB20656431FB406513912B506564420B605574624B806574725B906564420BA06574623
BC06554019BD06574724BF0655421DC006503711C106543D15C406533C14C406533C14C60655411CC70655411CC90655411BCB0656431ECB0656431E
CD0655401ACF05543F18D006574725D205533C13D30655401AD4064E3510D6063F2309D70644290BD905462B0CDA06472D0DDB054A300EDD064D330F
DE054D330FE006574726E106574624E205564420E4064B320FE5054D3410E7064B310EE8054B310EEA0544290BEB05452A0CEC0642260AEE06402309
F0063F2209F1063F2209F20642260AF406452A0CF506452A0CF606513811F806482E0DF906472C0CFB06533C15FC06503711FE053F2309FF053F2209
00078663240107886C340307815C1E04077E591C0607846931080783693409078368330A078061280B077A571C0D087F622C0E077C5D2410077D6330
11077B622F12077C653514077C6C4216077865381707765E2F18077663371A077157261B07715B2F1C076E57291E0756350F1F0755330F2107553510
2207593C1224075539122507513611260851371128074E331029074C320F2B07492D0D2C07492D0D2E074B300E2F0745290C3107462A0C32074A2F0E
34074C320F35074C320F36074C320F37074A2F0E39074A300E3A0755411B3C075644203D075039153F07564625400741250A4107462B0C4307543D15
4507472C0C460743280B470742260A490745290C4A074A300E4C074B310E4D074C320F4F0744290B4F0744290B510842260A53074A300E54074A300E
5607482E0D570742270A59073F24095A0744290B5B074D39185C07462D0C5E07442B0B60074C36136108452B0C630741270A6407462D0C6507442A0B
67073F2409680743290B69084D38146B07432A0B6C073E23086E074A330F6F0749320E70074D371272074C340F740749310E7507462D0C7707462D0C
780743290B7A07462E0C7B07452D0C7C073F24097E07432A0B7F07472F0D8007442B0B820742290A83074D3A1884075143248607503E1C8707514324
8807503F1E8A074F3B168C07503E1C8D0750401F8F07482F0D9007402609910750402093074F391494075141219608503F1E97075142219907534629
9A0753472B9B0754492E9C075141209E074F3A149F0751401EA107513E1BA207513D18A40752411EA507513C17A60753401DA8074B3210AA07523C17
AB07513811AC07482E0DAE074B310EAF074C3411B10755401AB20756431FB307523B14B507574725B607564523B70756431FB907574725BA07574826
BC0756431FBE0755421DBF07533B14C007523912C207553F18C307554019C4074D3410C60755401AC7074E3611C807533D17CA0755421DCB07554019
CD07553F18CE07543D15D007553F18D20755411CD308472C0DD5073F2309D5073F2309D80744280BD80744280BDA07492E0DDB073F2309DD07503711
DE07513912E007574725E10755421DE3074B320FE4074A300EE507482D0DE607492F0EE8073F2209EA07452A0CEB0742270AED0741250AEE0742260A
F0073D2108F10742260AF20744280BF407452A0CF507513911F607513911F807472C0CF9074F3610FB07503711FC073F2209FE084E3510FF074F3510
00088763240209866222030887682E0408825D1F06088362260709836226090983662E0A088368330B098368330D097A571D0E087E602810097C5D24
11097C602A12097D643114097D693B16097D6F4717097B6D4519087561341A087258271B087158281D086E582C1E09684A1A20085938112008593811
22085738112408583C132509573B1227095136112808563D1329084D33102B094D330F2C084A2E0E2E09482D0D2F094B300E3009472B0C320944270B
3309482D0D35094E351036094D330F3808462B0C390843280B3B0954401B3C0855401A3D095645213F0957472540084C341242084E3611430856421E
4408553F194608472D0D470942270A49084B310F4A084A2F0E4B094A300E4D094C330F4F08482E0D50093F23095109442A0C5208482D0D5409442A0B
5509442A0B57084025095908462D0C5A08472E0D5B08482F0D5D084F3C1A5E0948300F5F084E391461094F3E1D620952422164094A331065094B3511
66084B3310680851401E69084D38146B094D36116D084C36126D09503F1E6F084E3A1671084E391472094A341074094C361475084A320E76094C3511
78084D391679095040207B0841270A7C09452C0C7E08432A0B7F09472F0D81094D38138108472F0D83084B351084094E3B17860850402087094F3C19
89095042238A094F3C198B09503F1E8D084C36118F094F3B189009503E1D91094E391393094D391694084F3D1A9608503F1E97094D38159808524629
9A094F3C189B085245279C09503E1C9E09524325A0084C3511A109503E1CA208513E1AA409524323A509513E1BA709513E1AA80852401EAA09534220
AB084B3311AD084E3510AE09452B0CAF0854401BB008503712B20855421EB3084F3711B509574725B608564521B809574726B909574827BB0956431F
BC09584B2BBE0855421DBF08503711C00956421EC209543E16C3094E3510C50955411CC608543E19C809564521C90956421ECA09564420CC08543E17
CD09543D15CF09543D14D008533C13D109543E17D30941250AD40842260AD608492F0ED70940240AD8094A300EDA093F2309DC084F3610DC084F3610
DE09584929E00855421CE108533B13E2094E3410E409482E0DE508482E0DE608452A0CE809462C0CE90941250AEB0943280BEC0942260AEE093C1F08
EF083C1F08F109452A0CF208452A0CF409523912F509482E0DF608482E0DF708472C0CFA093E2108FB093F2209FC094E3510FE084E3510FF084C320F
000A7D551B020A866324030A866121050A876A31060A835F20070A7D581C090A8569320A0A83662E0B0A8369340D0A7F5F260E0A7A571D100A7E612A
110A7C5D25120A7C5F29140A7B612E150A7D6A3D170A7D6F47180A7B6C43190A7761321B0A7560331C0A725A2A1E0A715E331F0A684919210A512F0D
220A583811240A5A3D13250A563811270A533812280A523812290A553C132B0A4B300F2D0A4A2F0E2D0A4A2F0E2F0A4A2E0E300A4A300E320A472B0D
340A4A2F0E350A543D15370A492F0E370A492F0E390A492E0D3A0A42260A3C0A55401A3D0A55421C3F0A554019400A584B2B410A4E3714430A4E3611
450A553F19460A492F0E480A41250A480A41250A4A0A4B310E4B0A4B310E4D0A4D340F4E0A503711500A4E3713510A503A16520A513F1D540A472E0D
560A452B0C570A41260A590A513F1C5A0A4E37115B0A4C35125C0A4D3A1A5E0A53472A600A503F1E610A4D3815620A4C340F640A42290B650A4D3814
660A48300E680A4B3410690A4F3A166B0A503E1C6C0A4F3C186E0A503F1E6F0A514425710A524629720A503F1D730A4E3914750A462F0E760A4A330E
780A503F1F790A4F3E1D7A0A472F0D7C0A4A320E7E0A49320E7E0A49320E810A4B3613810A4B3613830A504122850A4E3B18860A4F3D1B870A504122
890A5144278B0A4F3C1A8C0A503F1F8D0A4E3C198F0A5041218F0A504121910A4E3B18920A4A3411940A4F3D1B960A4E3A16970A41280A990A4D3813
9A0A4F3E1C9B0A4F3D1A9D0A4F3E1C9E0A4F3B189F0A4F3B18A10A503F1EA20A4E3A18A40A4D3711A50A4B3511A70A524424A80A513F1DAA0A4F3914
AB0A4F3A15AC0A513C17AE0A544627AF0A53411EB10A55421DB20A513912B30A55401BB50A564623B70A56421EB80A564522B90A55421DBA0A553F19
BC0A564420BD0A55421DBF0A543E16C10A564420C20A513912C30A513912C50A533D17C60A513912C80A55411CC80A55411CCA0A56431ECB0A554019
CD0A564421CF0A523A12D00A55421DD10A4F3611D30A3E2209D50A44290BD50A44290BD70A472D0DD90A3E2209DA0A4D330FDC0A543F19DD0A584B2C
DE0A56431FE00A4E3510E10A4F3610E20A462B0CE40A482D0DE50A43270BE70A462B0CE80A41250AEA0A43280BEB0A41250AED0A3C1F07EE0A402409
F00A452A0CF10A45290BF20A503811F40A482E0DF50A472C0CF60A4F3610F80A4D340FF90A3D2008FB0A4F3610FC0A4E3410FD0A4B310FFF0A402409
000B835C1E010C866020030C866121040B856020050C845F20070B836021080B7D571C0A0C8362260C0B8369340D0C8369330E0C836833100B7F632D
110B7E612A130B7C5E28140B7D6635150B7B6230170B7B6739180B7C6F471A0B765F301B0C765E2E1D0B7259291E0B71592A1F0B705B2F210B5C3B12
220B53310E230B593A12250C563711270C583B12280B513611290C5137112B0C563D132D0B4C310F2D0B4C310F2F0B4A2F0E310C4B300F320B44270B
330C43270B350B4E3510360B533B13380C4C320F390B4E35103B0C43270B3C0B543F1A3D0C55411B3F0B543F19400B564421420C523C17430B44280B
450B543D15460C553F19470C492E0D480C462C0C4A0C4E37144B0B462C0E4D0C462C0C4F0B472E0D500B4F3813510B4B3310520B513D18540C43290B
560C543E19570B43290C590B513E1C5A0C5941185B0B52411F5D0B503A155E0B503D1C600B43290A610B462C0C630B442A0B640B482F0D650B49300D
660B49310F680C573D15690C5A441D6B0B4C37146C0B4B330E6E0C533B13700B4D3917700C4F3811720C4D3711730B4C3612750B42290A760B49310E
780B4D3812790C4D37137B0C5042257C0C4C36107E0C48300D7E0B472F0D800B4C3712820C4F4022830B4F3E1D850C504224860B504224870B4F3F1F
890B4F3E1D8A0C4B340F8C0C4D3C1C8D0B4F3E1E8E0C4E3A16900B514326910C4E3A16930B4D3916940B4E3915960B452C0C970B48310D990B3F2509
9A0B462E0E9B0B4D39169C0B4F3F209F0B4F3E1CA00B4E3A16A10B503E1CA20B514223A40C534A2FA50B4F3D1AA70C514020A80C4F3C19A90B503E1B
AB0C503F1CAD0B503C18AE0C534425AF0C513D19B10C513C16B20B513E1AB40B564524B50B55411CB60C533F1BB80B574827B90C553F19BB0B584A2B
BC0C55411DBE0B533B13BF0C55401AC00B543F18C20B4F3610C30C55401AC50C533D17C60B55411BC70B564522C90B564420CA0B543E16CB0B553F19
CE0B533B13CF0C523B14D00B533B13D20C3E2108D30C492E0DD40C43280BD50B42260AD70B492E0DD80B3F2309DA0C503812DC0C574725DD0C55421D
DE0B55411CE00B4D330FE10C472C0DE30B492F0DE40C45290BE60B452A0CE70B41250AE80B42260AEA0B41250AEB0B43280BEC0B3C1F07EE0B452A0C
EF0C45290BF10C523912F20C482E0DF40C4F3610F50C533C14F70B4D330FF80C3F2209FA0B4F3610FA0C4C320FFC0C43270BFE0B3F2309FF0C4B310E
000C8B692A020D876323030D7D551B040D866020060D835E1F070D87692E080D886C340A0D7D571C0B0C8569320D0D83662E0F0D8368330F0D836833
110D7B581D120D7F632C140D7D6029150D7C5F28170D7C6534190C7C6E46190D7A65361B0D79663B1C0D765E2E1E0D735A2A1F0D715727210D6E5729
230D53300E240D593811250D583811260C583B12280C5236112A0D5136112B0D563D132C0D5339122D0D4C310F2F0D4D320F300D462A0C320C462B0C
330D45290C350D462A0C360D4A300E380D4C320F390D482D0D3A0C4A2F0E3B0D462B0C3D0D533D173E0D55401A400D574726420D584A2A430D492F0F
440D43280B450D54401A470D513912490D4D35104A0D4F37124B0D523D1A4D0D42270A4E0D472E0D500C482F0D510D492C0B520D4F320E540D55370F
560D64512B570D644F25590D644C205A0D62491D5B0D51310C5D0D54330D5E0D52320C5F0D5C3D11610C54370F620D604213630D62491C650C553910
660D624616680D60461A6A0D61481B6B0C57421B6D0D5F491F6D0D5F491F6F0D5C4317700D5D4922720D5B4822740D4C300D750D4D330E760D492F0D
780D4B340F790D48310F7B0D472F0E7C0D4F3E1D7D0D4A33107F0D4A330E800C462E0C820D4E3A16830D4E3B17840D4E3D1D860D4F3E1E880C4E3B19
890D4B36138B0C4C37138B0D4D39168D0C4C36118F0D4F3D1C8F0D4F3D1C910D4F4021930D4A3410950D504122960C4B3613970D4A3310990D3E2409
9A0D3B20079B0D42290B9C0D4C39179E0D4F3D1B9F0D504121A10C4C3510A20D4D3814A40C534A2FA50D52462AA60D524527A80D4D3916AA0D514323
AB0D4F3B17AD0D524222AE0D503D1AAF0D524221B00D513F1DB20D524221B30D52401EB50D503B17B60D52401FB80D523B14B90D56431FBB0C56431F
BC0D4F3611BD0C503711BF0D55401AC00D533C15C20D56421DC30C55401AC50D56431EC60D56431EC70D56431EC90C56421ECA0C553F19CC0C574726
CD0D523A12CF0D4E3510D00D42270AD10D402309D30D44280BD40D402409D50C41240AD70D3F2209D90D503811DA0D55421EDB0D574624DD0D523A13
DE0D4B320FE00D472C0CE10D4A300EE30D43280BE40C45290BE50D41250AE70D43280BE80D41250AE90D43270BEB0D3C1F08ED0D462B0CEE0D452A0C
EF0D4F3611F10D482E0DF20D472C0CF40D533C14F50C533C14F70D3F2309F80D513811F90D4E3410FB0D43270BFC0D3E2208FE0D4A300EFF0D472C0C
000E845B1D010E835C1E030E886526040E7D551B060E876526070E825D1F090E886C350A0E8461240C0E8361250C0E8361250F0E836933100E836833
110E7E5D21130E7F622B140E7D5E25150E7D6029170E7D6738180E7C6535190F7C66361B0E7C6C441C0E7965391E0F755E2E1F0E725827200E715727
220E6B501F230E604014250E5A3A12260E52310E280E563911290E573C132A0E5338122C0F543A122E0F4E33102F0E4A2E0E300E492D0D320F492D0D
330E492D0D350E472B0C360E482C0D380E513812390E4D330F3A0E4A2F0E3B0E4A300E3E0E55411B3F0E553F19400E574623410E533D18430E54411E
450E4C3210460E452C0F470E503812480E4A310F4A0E44290B4C0E492C0C4D0E4C2E0C4F0F5D3C11500E593B10510E56360E530E57370F540F57330D
560E6A5123570E684C1C580E674B1D5A0E56340D5B0E59370E5C0E55320C5E0E6141125F0E644413610E5F3F13620E684C1D640E614112650F603E10
670E5C3C12680E654716690E6040136B0F5E3C106D0E644D246D0E644D246F0E644E26710F6A562D720F69572F740E4C2D0B750F5A3C10760E50320D
780E50340E790E543C147B0E513A157C0E4A35147D0E503F1E7F0E4D3A18810E4A3310810E4A3310830E462D0C850E462F0E860E4D3A16870E4D3915
890E4B34108A0E4E3B188C0E4C3A188D0E4B35108F0E4E3B19900E4E3B19910E4F3E1E920E4E3C1A940E4E3D1C960F4E3B19970E493210980F3F2509
9A0E3A20079B0E3519049D0E4B35109E0F4C350FA00E4F3C1AA10F4E3A17A20F4F3E1CA40E4F3D1BA50E4F3C18A60E503F1DA80E514426A90E4F3B17
AB0F4A3412AC0E4E3A15AD0F504020AF0E513F1DB10E524526B20F514222B40E503B16B50E524121B60F503B16B80E4D3510B90E533D17BA0E55411C
BC0E503711BE0E55401ABF0E55411BC00F4F3711C10E543E17C30E4B310FC40E54401BC60E56431EC80E543F17C90F543C15CB0F543D14CB0F543D14
CD0E533C15CE0E523B13D00F3D2008D20E462A0CD30E43280BD50E462B0CD60E3F2209D70E4D330FD90E55401ADA0E584929DB0F543E16DD0E4A300E
DE0E4C320FE00E492F0DE10F3E2108E30E452A0CE40E43270BE50E402309E70F41250AE80E42260AEA0F472C0CEB0E472C0CEC0E462B0CEE0F513911
EF0F492E0DF10E472C0CF20E4F3610F30E533C14F50E3C1F08F70E513911F80E4D3410F90E4B310EFA0E43280BFC0E44280BFD0E482D0DFF0E4D330F
00108E6D2E0210835B1D0310865F1F04108A682A06107C531A0710835C1E0910825C1F0A1087662A0C108463260D0F8361250E108361250F10856932
1110836933120F7E5C2014107D5B2015107E612A17107D612C18107C612D1A107C64341B107C673A1D107B6C441E107865391F0F7560332110725A2B
220F715C31240F5F3F1325105D3D12261053310E281054340F2A0F573B122B0F5136112C0F543A122D10563D132F0F4C310F30104D330F321045290C
3310492E0D34104A2F0E360F45290B3710462A0C390F4C33103A104D34103C104F35103E0F4F36123F1054401B400F55411B42104D35114310492E0D
4510563D14460F4E361147105B3E1349105E3E114A106242134C106241124D10694A194E0F4F2C0A501059340D5110502908521059330C54105A340C
55105B350D571059320B5810603A0F5A1072521B5C0F5F3B0F5D0F6340115E106B48155F106E4F1B6110694613620F634112631064401165105B360D
660F58340D68105A350C69105D380E6B0F5E3C106D1057320C6E10603E106F10542F0A701069491672106B5122730F67532975105B3A0F770F5D4012
7810654C1E790F5F471C7B104826087C104D2D0B7D104929097F10553A12800F4E360F8210594D2E8310564A2C851051462A86104F3F208710483110
890F4C38168A104C38148C104E3C198D0F452D0C8E0F4D381490104B340F910F4A340F92104E3B1994104F3F1F95104F4020970F47300F98104E3E1E
9A0F40270A9B1048310D9D103A1F069E10452D0CA0104C3613A1104E3D1CA2104E3D1BA40F4F3F1EA6104E3C19A60F4E3915A8104E3B17AA104F3C1A
AB10504122AD0F504020AE0F514120B01050401EB01050401EB20F514222B40F503C17B510513F1CB610503D19B81051401DB90F523E19BA10513D18
BC10513C16BE0F55421CBF0F533B13C11055421DC210492F0FC30F513912C50F55411CC60F55401AC80F553F18C90F543C15CA10553F18CB0F543D14
CD104F3611CE1042260AD00F3D2008D10F492F0ED30F44290BD40F482E0DD510472C0DD70F4E3410D910574624DA0F56431FDB10503811DC104F3610
DE0F492F0EE00F452A0CE110452A0CE31042270AE40F41250AE50F43280BE71041260AE80F41250AEA10472C0CEB0F472C0CED10513911EE0F513911
EF10472C0DF110533C14F2104A300EF41042260AF510513811F7104A300EF81045290BF90F44290BFA0F3E2209FC0F452A0CFD0F492E0DFF0F533B14
001188612102118D6A2C0311835B1E0411855E1F061189682B07117B521A0811815A1D0A11825D1F0C11886C340D118463270E117E581C1011856932
111183662E131183683314117D5A1E16117E622B17117D5D2519117C622E1A127D63301B117B64331D117C6E451E117B6D451F117864372111756034
2211725A2A2411705B2E2511654718261159371028115A3B122A11593C132B12583A122C115439122E11563C132F1150361130114C310F3211492D0D
33114A2F0E3511492E0E361143270B3711462A0C39115037113A114F36113B114C330F3D114A2F0E3F11492F0F40114A31104211543C154311583D14
4411644C20461160401347115E3C11491156300C4A116B4A164C116A48164D115C360D4E1158300B50115F380E511158300B53115A320B5411582F0A
5611582F0A571166401158116F4C175A116E4B165B1173521E5D116F4A145E117556226012592E096111623B0E6211552B0964125B310B6511664011
6611623C0F681159320B6911552D096B11562E0A6D115B350C6D115B350C6F11603C0F71116E511E721170582973116D54257511654515761159350D
781162421279114E2A097B1154320C7C115F41137D1166522B7F11645028801160491E8111604C2483115D49228511594724861156462588114E3A17
89114D38148A114C36118B114C38138D114D39158F114E3E1D90114F3E1D91114E3A1793114E3C1A94114E3B1995124F412297114E3D1B98114D3B18
9A114D3C1D9B11442C0B9D114027099E11391E06A0114C3815A1114D3916A2114E3B18A4114F3E1CA611504123A611504123A811504021A9114F3F1E
AB124F3D1AAC114D3914AE114F3B18AF114F3D1BB1114F3F20B2114E3813B411524628B51153482CB611503F1CB811513E1AB911513E1ABB11513E1A
BC11513E19BE114C3410BF11523C17C111513913C211533D17C311564420C511564421C611554019C81155401AC911564421CB11543E17CB11543E17
CD11452A0CCE113F2309D01143280BD211492F0ED31141250AD411402309D5114F3510D711564420D91155411CDA11533B13DC11462B0CDD11492F0E
DF1141250AE01143280BE111462B0CE21142260AE411402409E511402409E61141250AE811452A0CE911472C0CEB114F3610ED11492E0DEE11472C0D
EF114F3610F111492F0EF2113E2108F31143280BF5124A300EF711452A0CF811402309F911462B0CFB114A300EFC114B320FFE1155401AFF124E3510
00128D682802128E6F3203138E6E3104138D6B2C06128B692B07138A672708127A521A0A137F581C0B138763230D138664270E128564281012836024
11128569321213856932141383693315127C591E17127F622B18127D5E2519137C5D241B127C64321D137C67381E127D6F471F127B6D4620137B6B43
221275603423127259292513715B2E271254310E281352300E29125737102A125637112C135538112D13573C132F12553C1330124E331031124D320F
331351371135124B300E3612462A0C371244280B39124A2F0E3B124C320F3C134D330F3E135E48203E12472C0D40136343154113684A1B4312674917
44137760304612623E1147136E4C194913714D174A126945144B126640114D1379561D4E137B5E294F136B451351125C330C5312663F1054136F4814
5612653D0F571278551B58127B5E285A127652195B127959205C1274511A5E126B4512601363390D611268411163125C330B64125B310B6512623B0E
66125C330B68135D330B6A13643C0F6B125C350C6C136B45126E126B47136F136C47137113724E16721374562174136B481474136B48147612603C0F
77135F3A0E7913552E0A7B1258350D7C136848157E126A552B7F136D572B8012664D208212665732831368552C851366552F86125F4E2A88135C4114
89135D48208A135A441C8C124E3D1B8D1351401F8F134C371390124E3E1D91134D3B1993134A351294124D3A1795124F412297124D391699134F4020
99134F40209B124D3A189D123F25099E1241280A9F13452C0CA11248300DA213442C0CA4134E3A17A5134B3511A7134C3611A81348320FA9134D3813
AB124F3D1AAD134C3712AD134C3712B0134F3C19B1134E3915B2134F3D1BB4124F3B17B512514324B7134F3C1AB812513F1DB913514223BA13524222
BC13503D19BD124C3511BF1253401DC013523F1BC11353401BC31255421DC41356431FC612553F18C713564420C913523912CA12523A13CC12472D0D
CD133E2108CF1342260AD012452A0CD112472C0DD3134D340FD4134F3610D61255421DD712574623D81256421EDA124C320FDB12482E0DDD13462B0C
DE12462B0CE01341250AE11241250AE31342260AE4133F2209E512402309E71245290BE812472C0CE91244280BEB12513911EC12492E0DEE13533B13
EF12533B14F113462B0CF212452A0CF312523A12F5124A300EF712402409F812462B0CF91243280BFA13503711FC1255401AFD13503711FF124E3510
0014906B2901148C642203148E692804148E6C2D05148D6C2D0714845C1D08148963210A147D551C0B147F571C0D148661210E148664261014856429
11147E591D1214826023141483662E151483693317147B571D18147D5D231A147C5C221B147E64311C147D63301E147D693C1F147B673A21147A6A41
2214765E2F241472592925147157262614715C3028145F3F132914522F0D2B14502F0D2C145A3D132E145337112F145137113014563D1432144C300F
34144A2F0E3514482D0D36144A2F0E381443270B3914462A0C3A14482D0D3C145E4A233D146144173F14735E314014725520411473531E43146F4D1C
44147A5C2646147551194714633A0E4914714A144A147D591D4C147D591D4D147D5D254F14724A15501481632C511480622952147C571A5414744D15
5514775016571479521758147952175A147048135B146D44115D14744C155E146A40105F146A4010611462370C6214673C0E63146E451265146B4211
66146A42106814653B0E6A146B43116A146B43116C14744E156E14633A0E6F146E4813701474501672147859217314724F187414785C2776146D4A15
78145E370D79146A47157B1459330C7C146C4D1B7D147158287F14715C308014705B2F82146B512183146D5A3185146A562D8614664D1F8714644B1D
8914624A1E8A14614B228B14604E288D145C4C298E145848259014503F1F91144C381492144D391494144E3B1895144E3E1F97144E3D1C9914504427
9A1451482F9B144F40209D14462E0C9E1442290A9F14432A0BA1143A2007A2143C2207A4144C3B1BA6144A330FA7144A340FA8144B3410A9144D3813
AB144E3A17AD144C3712AE144C3610AF144C3712B0144E3A17B2144C3611B4144C3612B5144F3E1DB7144E3B19B7144E3B19B9144F3C18BA14503E1C
BC14503D1ABE14503D19BF14524323C014503B17C214513B14C31453401CC414533C15C614554019C714564421C914543F18CA14513912CC143F2309
CD14462B0CCF1441240AD0144B310ED214482E0DD314503711D414543E16D61456431ED714543D14D9144C320FDA14492F0DDB144A300EDD14452A0C
DF1441250AE01442260AE11443280BE3143F2209E414402409E614462C0CE71444280BE8144D340FEA14492E0DEB14472C0CED14533B13EE14452A0C
F014462C0CF1144F3610F2144E3510F41442260AF51441250AF614492E0DF8144C320FF914523A13FB14543D16FC144E3510FE1443280BFF14402309
00158F692502158E692702158E692705158E6A2A05158E6A2A07158B66250915855E1F0A158A68290C157E561B0D167D551B0E168661211015886C33
111585652A13158260231415856932151583662E161683662E18157A571D19157D5D221B157C5C221C157D64301E157B612D1F157D6A3E21157C6D45
2315765E2F2315765E2F25157258262716715A2C2815694B1A29155F3F132B155A3A122D15593B122D15593B122F155438123115553C133115553C13
33164E331035154A2E0E3616472B0C3716482D0D391545290B3B167458253C1570582A3D157358263F1571501C401577551B42157B5A2043157F6530
4415826D3D46156A411148156A4011491688703D4A1686672D4C158368334D16744B174F16826128501583622751167E5619521571471354167F5719
561579501657157D561959156B3F0F59156B3F0F5B157A52175D157B54175E15774F155F156E431161167D55186215693E0F64156D431165166E4411
67166C41106815754D156916663A0D6B156E46126C157049156E16754E166F156A41107116775218721577531A731674501A741578551C7615785923
78166F4A1579166B45127B156A46137C157459267E157560337F1576633880157667408216745E2F831674603485156F5D3586156C572B8715694E1E
88156850238A156650268B156655308D155D43178E1664502790166356359116615535931657421C94154E3D1D96154C371297154D3A1798154D3916
9A154E3E1D9B154E3D1C9D15452E0E9E15402609A0153D2308A116391E06A315442B0BA4154D3B19A5154E3C1BA6164F3F1FA8164E3D1BA9164D3915
AB154E3C1BAC15514529AE16504224AF154F3E1DB1164C3713B2154D3813B3154E3A16B5164F3C19B6164A320EB8164D3815B9154F3D1BBB164E3B17
BC15514222BD154D3714BF1551401EC115524120C216534729C3154E3915C515554524C615574725C715543D14C915523B13CA15462B0CCC1541250A
CD1544290BCF16462B0CD01541250AD1164D330FD315503812D515574624D61555411CD7164F3610D8154E3410DA15482E0DDC1542260ADD15452A0C
DE15402409DF1643270AE116402409E31643270BE41543280BE6164C320FE7154D330FE816492E0DEA15472C0CEB154E3610EC15523A12EE15402309
F0164D340FF1154E3410F215462B0CF41541250AF5154A300EF716533B13F815533B13F915543E16FA15533C13FC15492F0EFE153F2309FF1543280B
0017916C2801168F692503178C652204178F6D2F06178D692A07168E6D2F09178C68290A16835B1E0B17845C1E0C16855E1F0E177D551B1017876324
1116886B331217886B3314177F5A1D1516856932161785693218168267311A167D5C221B177D5C221C177E612A1E177D612C1F177D643221177E6D43
23177B6C432416765F2F2517755E2E2716715A2C2816705C302A176345172B1755330F2C175939112D175535102F175638113017573C133217543B13
3317563D1334174B300F3617503611381771592B3917704F1B3B1775531D3C177F64303D1674521B3E1782662F4017815F234117815D1F4317876A32
441684683146177850194717896C3449178B733E4B17845E1F4C178057184D17835C1C4E178057184F17704310511782591A53167D541754178B6D33
55178763235717855E1E5816805A1E5A1787662B5B178A6E375D178762215E1788672B60177D551861167D5518621788692E631680591965177C5417
67176E421068176E43106A1765380C6B166F46126D17734A136E17744C146F17693E0F7116775218721674501A741777511875176E471376177A5418
7717744F1779177450187B177A5B247C177E6A3C7D177E6C407F177A633380177A643681177860308317766031841670552386177460338717746239
88176F56258A176E582C8C166751268D176A562C8E1768552C9016635635911761491D93175E4921951758451F951758451F971750422298164E3B19
9A174E3C1A9B174E3C1A9D174F3F1F9E174C39179F17422A0BA1173B2107A217361B05A4174F3F20A6174F3F1FA7164E3E1DA8164E3D1BA9174A3410
AB174A3310AD17442C0CAE16504224AF174F3F1EB1174D3814B2174D3915B4174F3E1DB5174E3B18B7174E3A16B7174E3A16B9174E3812BB174F3D1A
BC164F3D19BE174F3C18BF17514121C117524424C216534729C31751411FC416513C17C617544729C81754411EC917442A0DCA17402409CC1742260A
CD1743280BCF173F2309D0174D330FD117513912D317574623D41756431ED6174C320FD717462B0CD817492F0DDA1645290BDB163E2209DD17402309
DF1741250AE01742260AE1173D2008E317452A0CE41743270BE5174C320FE717492F0DE817472C0CEA17523912EB1742270BED174A300EEE174E3510
EF174B320FF1173F2209F216402309F417482D0DF5174C320FF71755411BF816553F18F916503812FB17462B0CFC17402409FE174A2F0EFF164A300E
00189575370118926D2A03188E66220518906E2F0518906E2F08198B632108188962220A188C6A2B0B18835B1E0D188A67290E198A682A0F187E561B
111887632412188663251419886B3315198565291719825F22181883662E1A188266301B1879551C1D187E612A1E187C5D241F187C602A20187D6534
22187D6B3F24187B6C44251878653A2618755E2F281872592A29197158282A186E57292C1852300D2D18593A112F1952320E3119583B123218513711
3419694E1F351851361136186749193718775D2A39187B5B233B187650183C1882652C3D18815E223F1886672C401887672C41188C78484318896E36
4519805719461886602047188D743E49188D71394A188C6C304C187F54174D188B6A2C4E18754914501876491451188B6A2D52188E703554188C6C2F
55188C6A2B57188B682858188862215A1889621F5C198E71365D18865E1D5E188A67285F198A6320611989621F62188A6A2D63198A642266198A6728
671881581968187D531669186F43106B18784E146C187045116D18774E156F18744A137019754C16721883652C741887734475188672437619877241
77187C571B79187D5C227A188067347C198166317D188272487F187A5A2280187858208118795C278318785D2A8518755A278618765F2F8818745E31
891870531F8A18725C2F8C186F592C8D186E5B318F186B572D9018664C1D9119684E1E9218634819941962471896185D4B2697185A49259918503D19
9A195746229C185042259D1850452A9E184E3E1E9F18432B0CA1193B2107A218361B05A418462F0DA6184C3816A6184C3816A819462F0DAA194A340F
AB184E3D1CAD184E3B18AE184E3C19AF184E3C1BB1184D3915B2184D3814B4194D3916B5184D3917B6184E3A16B7184D3A17B9184D3712BA184F3C19
BC184E3A16BD184E3A17BF184F3D1BC0184D3813C11850401EC319503E1BC519503E1BC61852411FC718544729C918534323CA18472D0ECC1841250A
CD1941250ACF184A300ED0184E3410D218584A2AD31855411BD418523A13D619472C0CD7194A300ED818482D0DDA18452A0CDB18452A0CDC18402409
DF1843280BDF1843280BE11842260AE21844290BE4184B310EE619472C0CE7194E3510E8184E3510EA1842270BEB183F2309EC184A300EEE184B310E
F0183E2208F11843280BF218462B0CF4184B310FF518543E17F61854401AF81943280BF91844290BFB194A300EFC18472D0DFD18482E0DFF18533B13
00199573330219926C28031A926C2805198F6926061A8F69250719886020091A855C1E0A198E6F330C1A8D6B2C0D1A855E1F0E198A682A101A89672B
111A7D551B121A866020141A866223151A886C331719825F22191983662E1A1A83662E1B1A8369331D197E5E251E1A7E5F26201A7C5D25211A7C5E28
22197C663624197B693E251A7C6D44261A7B6D46281A7662352A1A7157262B1A715C302C1A694B1A2E1A53310E2F1A5A3A12311A593C13321A593D14
341A76561E341A76561E361A79541B371A805C21391A7F591C3A1A8664293C1A8862213D1987672C3F198A6D3340198E7844421A8D6A294319825C20
441A855B1B461A825618471A885E1B491A8E68264A1981571B4C19875F1D4D1A865A194E19885F1D501A957D47511A8C6624531A82571A541A845818
561A917133571990743A58198D68265A198D6A295B1A8B631F5C1A8F6A285E1A9070325F1A8E6B2A611989621F631A8D692964198A6829661A8E743D
661A8E743D6819886322691A8D6E336B1A87601D6C1A8F7B4A6E1A7F571B6F1A7D541A701A734915721A8A6E36731A886C35751A876C35761A86692F
7819836730791A7D591F7B197E5D237C198166317D198167347F197F663280197E6532821A7C5A20831A7B5C24841A7A591F861A795C27871A785B25
891A704D178A19745B2B8B1A7459258D1A7561358F1A715A2C90196C5427911A6D5221921A6B5121941A695226951A654B1D971A655128981A645531
9A195746229B1A5E52339D1A52401D9E1A52492F9F1A504529A11A3E2509A31A40270AA4193D2408A51A462E0DA71A40270AA819462F0DAA1A462E0D
AB1A4E3C1BAD1A4F3F20AE1A4E3C1BAF1A4C3611B11A4C3814B21A49320EB41A4D3813B5194B340FB6194C3611B81A4A330FB9194C3714BA1A4E3C1A
BC194B3411BD1A4E3A16BF1A503F1EC11A4C3511C21A4E3813C41A50401EC41A50401EC61A514221C71A524222C91A534424CA1A544626CB1A503913
CD1A41260ACF194F3610D019533B14D21A553F18D21A553F18D41A4C330FD619472C0CD71A462B0CD91A472C0CDA19462B0CDB1A43270BDD1A43270A
DE1943280BE01941250AE11A43270BE31A533B12E41A492F0EE519492F0EE7194E3510E819523912EA193F2309EB1A4E3510EC1A4A300EEE1943270B
F01A44290BF11A492F0EF2194A2F0EF419543F19F51A4F3610F71A43270AF81943280BF91A43270BFB1A492F0EFC19462B0CFE1A564522FF1A574624
001B946E2A021B957333031B94712F041B93702F061B916B27071B8F6925091B8E6A290A1B83591D0C1B8E6B2C0D1B8D6B2C0F1B855E1E101B8B692B
111B89682B131B855F1F141B876426151B866121171B856529181B7E591D1A1B8568311B1B83662E1C1B8369331E1B79561D1F1B7E6028211B7C5D25
221B7C5F28241B7C6534251B7B6638261B7D6F47281B765F2F2A1B7259282B1B7159292C1B715D322E1B5B3A112F1B54330F301B5A3B12321B785B26
341B806128351B815C1E371B856123371B856123391B80591D3B1B8D6D303C1B8D6C2E3D1B8C68283F1B947E4B401B8F6E2F421B937941431B8E6B2C
441B895F1C461B895E1A471B754611481B8154174A1B895D1A4C1B8E67264D1B8A5F1C4E1B865919501B977E46521B957639531B916D2C541B764611
551B7D4E14571B937234591B94773B5A1B8F67225B1B8F68255D1B9374375E1B8F6621601B8D6522611B917234621B917032631B907031651B8E6A28
671B8E6D2D681B907339691B937F4C6B1B8E70356C1B8D6D306E1B8963246F1B87601F701B704310721B8B6E34731B8D743F751B856021761B845F20
781B7D571E791B86682E7B1B815C1B7C1B805B1D7D1B8363287E1B7D591E801B846E3C811B81652E831B806732841B7E6028861B7A591E871B7B5D26
891B795C278A1B785C278B1B75541B8D1B79663A8E1B765E2F901B75643B911B71592A931B6E5627941B684B1A951B684B18971B69552B991B66532C
9A1B6350289C1B62593C9C1B62593C9E1B5746239F1B534424A11B4D3A18A31B422A0BA41B472F0DA51B462E0DA71B49320EA81B47300DAA1B4C3917
AB1B4A3412AC1B4D3A17AE1B4E3D1CB01B4D3814B11B4C3712B21B4D3813B31B4C3611B51B4E3B19B61B4D3916B81B4E3B17BA1B4D3916BA1B4D3916
BC1B4C3713BD1B4D3916BF1B4E3C18C01B504121C21B4D3712C31B4D3712C41B4F3E1CC61C50401FC71B524425C91B4F3C18CA1B54482BCC1B523E19
CD1B49300ECE1B4F3611D01B574725D11B55411CD31B4E3410D41B4A300ED61B44290BD71B45290BD81B462B0CDA1B42270ADB1B41250ADD1B3E2108
DE1B402309E01B43270BE11B492F0DE21B533B13E41B472C0CE51B4E3510E71B44290BE81B3F2209EA1C4A310EEB1B4A300EED1B3F2309EE1B462B0C
EF1B43280BF11B513812F21B553F19F41B4E3510F51B492F0EF61B42260AF81B472C0CF91B4A310EFA1B4F3711FC1B533B14FE1B574828FF1B4B3110
001C95712E021D906722031D916722041D94702D061C926D2A071D926D29091D8D66220A1D8F67230C1D835A1E0D1D8C68290E1C8E6C2E101D8B6626
111D845B1D131D896729141C835D1E151D825B1D171C886C33191D86662B191C7E581D1B1C8568311C1C83662E1E1D8369331F1D81642C211D7E6029
221D7E612A241D7C602B251D7D6738271D7B683B281C7A6B422A1D765F2F2B1C7258262C1D725A2B2E1D6F582A2F1C5A3912301D7F6027321D87682F
341D8B6D33341C7E571A361D89601C371C865D1C391C8B66243B1C8E69273C1C8F6B293D1C957F4B3F1C8D6624401D916924411D926923431D8B6223
441C916923451D926A25471D7D4D13491C946F2D4A1C96773A4B1C9472344C1C8E631C4E1D885A19501C865918511C895F21521C957434541D8E611D
551D8B5F1C571D825215581D7745105A1D91661F5B1D997E445D1C9472325E1D946F2C5F1D967537611C95773B631C916C2A631D94702F651C917030
661D97804A681C98895B6A1D967E476B1D957E486C1C91763E6E1D8A611F6F1D92773F711C865F1E721D7D5015731C855F22741D724410761C835C1C
771D744712791D845D1D7B1D7B51167C1C7950177E1D7F56177F1D774E14801D764C14811C805D20831D775016841C7E5C20861D7A5317871C7C5C23
891C7D622D8A1C79591F8B1D7B5F2A8D1C76561D8E1D785820901D7A6537911C766236921D765D2C941D76643A961D725C30971C6C5528981D6C5120
9A1D6A53269B1C66532B9D1D6656309E1C5C451BA01C5A4F32A11D5C4F2EA31C473110A41D493311A51D3F2609A71C3F2609A81C442B0BAA1D462E0C
AB1D49320FAD1C4B3611AD1C4B3611AF1C4D3B1BB01C4E3E1EB21D4F4021B31C4E3E1DB51D4D3814B71D4C3712B71C472F0DB91D4A330FBB1C4D3915
BC1D4C3611BE1C472F0DBF1C49320FC01D452D0CC21C4E3B18C31D4E3B17C51C50401FC61D514223C71C503D1AC91D503F1DCA1C503D19CC1C52411E
CD1C513E1DCF1C503914D01C54401CD11D4B320FD31D482E0DD51D402409D61C452A0CD71D41250AD91C42270ADA1C402409DC1C3F2309DC1C3F2309
DE1C43280BE01C482E0DE11C533B13E31D4F3610E41C4E3510E51C523912E71C3F2309E91D4A310EEA1D452A0CEB1C45290BED1C462B0CEE1D4D330F
F01D553F18F01D553F18F21D4F3711F31D45290BF51D402409F61C402309F81D523A12F91D543E17FA1C523A12FC1D533E1AFE1C462C0DFF1C472D0D
001E977431021E96712D031E916823051E946F2B061E957535071D926D29081E926B270A1E8F67220C1E906D2C0D1E855D1F0E1E8D6929101E8E6C2E
111E8B6828121E845C1D141E8A6728151E7B531B161E80591C181E835D1F1A1E86672C1B1E7D571D1C1D8568301E1E83662E201E81632B201E81632B
221E7E6129241E7D6029251E7C622D261E7C6433281E7B673A291E7C6D452B1E755E2F2C1E745F312D1E735B2C2F1E7C571C301E815A1C321E8E733A
331E90763F351E8D6826361E8E6723371E94773C391E885E1F3A1E9471303C1E9574343D1E946E2A3F1E8C611F411E936922421E926822431E97712D
441E956D28461E83551B471E885919491E8B5E1C4A1E9166214B1E9773324D1E9B7D404E1E997532501E865717511E77440F531D95712F541E7A4914
551E825114571E865717591E8251145A1E9369225B1E946F2E5C1E956D265E1E9267215F1E946C26611E936921631E9B854F641E9B8753651E987B3F
671E987F46681E96793D6A1E9C8E606B1E9A8A596D1E9372336E1E9270316F1E906B28711E885E1D721E886021741E7B4D13741E7B4D13771E8B6829
781E815618791E8A67287B1E8A66277C1D7B52177D1E8966277F1E7C5316801E7C5216811E704410831E714611851E7B5316861E764D15871E816127
891E7A561D8A1E8168358C1E8068368D1E7958208F1E7E6839901E7C6433911E7B6434931E796639941E78663A951E755D2D971E715625991E705C31
9A1E6F5B319B1E6E5B329C1E6A53269E1E6858329F1E675935A11E61512DA31E59451FA41E543E16A51E49320EA71E3C2207A81E452D0CA91E452D0C
AB1E452E0DAC1E49320FAE1E48310EAF1E4B3512B11E4F4021B21E4F4223B41E4F3F20B51E4F4123B61E4F3F20B81E4C3611B91E4C3612BA1E4E3B18
BC1E4D3A16BD1E493312BF1E442C0CC01E462D0CC21E4B340FC31E4F3E1CC41E503F1EC61E514426C71E4F3C19C91E524425CA1D503E1BCC1E503D19
CD1E524222CE1E534423D01E44290BD21E4A300ED31E472C0CD41E3E2108D61E402409D71E42260AD91E402409DA1E41250ADB1E3C1F08DD1E44290B
DE1E472C0DE01E492F0EE11E472C0CE21E4F3610E41E44280BE51E3F2309E61E4F3610E81E4A300EEA1E41240AEB1D402409ED1E4D330FEE1E533B14
EF1E55401BF11E4F3610F21E44290BF31E43280BF51E4A300EF61E462C0CF81E55421DF91E574623FA1E574725FD1E4D340FFE1E4C320FFF1E472D0D
001F987430011F987431031F96722F04209877370520967331071F9573330920936F2C0A1F9169240B1F9069240D1F8F6A280E1F8A62211020855C1E
111F8E6E31131F845C1E141F835B1E161F7E561C171F7F581C181F8763241A1F88692F1B1F86672D1C1F7D571C1D1F825E201F1F83662E2120836933
231F7E612A23207B581D251F7D612B26207D622C281F7D693C2A1F7C6C442B207B693E2C208260232D208866292F208C6A2B311F8F71363220906823
331F906F2F352090651F3620946B24371F936D2A391F936C283A1F95702D3C1F997B3F3D1F87591B3F1F98722D401F977433411F936821431F9A7837
441F9D8247461F987028471F9A7633491F8B5E1E4A1F9971294C209F7F3F4D1F9C7C3B4E1F9D80434F20986F2A521F814F14532079450F541F926825
55208B5C1A571F804E13591F7A47105A1F78440F5B1F75410E5D1F98722C5E208F611C5F1F895A19611F956D2663209B7B3C641F9C844B651F9A7F44
671F977534681F997E45691F9B85506A1F9A834D6C2091661F6E1F9473366F1F94743670208D621D721F8F682373209372327520927233761F917439
78208E6C2E79208C68297B1F8E71377C208E6E327D1F8F78447E1F825A1D8020855D1E811F704410831F6F43108420764B13861F784F15881F6B400F
89208260258A208261248C1F7853198D1F7E622C8E1F806633901F7E6635911F7F6E42921F7C66369420795D28961F73541E9720786132981F776841
9A1F7055249B206F511C9D206F57289E206F5C339F206D5A30A120664E20A32062491CA420604A1FA51F594723A71F4B3613A81F41280AAA1F432A0B
AB20442C0CAC20432B0BAE1F472F0DAF1F48300EB12048310EB21F4D3C1AB4204C3713B520483210B61F4E3C1BB81F4E3C1ABA1F4E3B19BA204E3E1E
BC1F4E3E1DBE1F4C3712BF204B3510C01F4D3814C11F4F4020C32051462AC5204F3F1EC62052472CC81F503E1DC91F514222CA1F503F1ECB1F4F3D1A
CD1F524323CE1F513E1AD02054482BD11F42280BD31F41250AD520402409D520402409D72043270AD9203D2008DA1F3C1F08DB1F462B0CDD20523912
DE20492F0EDF1F492F0EE11F4F3610E31F43270BE41F3F2309E61F4F3610E71F4A300EE81F44290BE91F41250AEB1F472D0DED1F533D16EE204F3711
EF1F503711F11F44280BF21F3F2209F420523912F51F4C330FF720564521F81F55421DFA1F492F0FFA1F492F0FFC1F4C320FFE1F4B320FFF1F543D16
00219B793701219A773403219876340521977533062196723007218F6623092194702D0A219472320C21926D2B0D208F69250E218F692410218E6A2B
112183591D13218E6D2F1420835B1E16208A672917218A672918218660201A20825C1F1B21825D1F1D218769301E217D571D1F21825E202120836933
222183693324217B581E25217F632C27217D632E28217D64312A218169372B2187682D2C218A692B2E208E743C2F218F68233021916C2A3221936D29
33209068233521946A2336219978373721997532392199732D3B219C79363C218F62203E2193651D3E2193651D4020966B2241219E7D3B4321A18447
4421A2884C46209C783447209F83454921A694614A219F7D3A4C209F7F3F4D21A07F3F4E209D7B38502077420E512195661C52218E5D1954218A5817
56208A5A17572196671D582096691F5A208554155C219469235C20966E295E219568205F2191631B612093651C632199712A63209B7B3C6520997634
6621976E26682191651F6921946B276B20987B3D6C219876346E219672306F2198783A70208D621D7220916A267421977B4075219576387621926D2A
78208E6C2E7921957D457A21957C447C208E6E327D208C692A7E208D6D30802189601D8121917B4783218C6C318420764B1386218158198821734812
8921835D1D8A21876A318C21825F208D2184672F8E21805E22902179531892217E5F2693217E64319420795D2896217C643397217C693C9921765A26
9921765A269C217359289D217156249E21715B2E9F2172623BA1216A5223A32168542BA421634718A521635027A621604B23A820503914AA21514325
AB214D3916AC214C3816AE204D3916AF2147300DB12048310EB22149320EB3214D3B18B5214C3712B6214C3814B8214F4224B9204D3A17BB2148300D
BC204E3D1DBD204E3C1ABF214E3B18C1204F3F1EC22151472CC32051462AC5204F3F1EC6214E3B17C8214F3E1CC921503F1ECB214F3D1BCB214F3D1B
CD21514120CE21503D19D021524425D121503C17D320482E0DD421472D0DD52142260AD7213F2209D921472C0CDA21452A0CDC21513911DD20523912
DE21472C0DDF20472C0DE12142260AE321513811E420503711E62141240AE72141250AE82041250AEA214C320FEB2155401AED214E3510EE21492E0D
EF2144280BF1203F2209F221492F0EF421543E17F52155401AF721533D18F721533D18F9214D330FFA214D340FFD21553F18FE21533C14FF20543E18
0022976E26012299753102229A7837042398702A0622977431072296712C08239776350A22946E2B0B229575350D239472310E22916A2610238F6722
11228F6D2E1222835A1F14228E6B2B15228D6B2C1722865F1F18228A682A19238B692B1B237E561B1C22845E1F1E22876A311F227E581D2123825E20
222283662F232283693325227B581E27227D5E2528227E6430292282642C2B228C68272C229172352D2293763A2F22936D2930239A7B3B3222987738
3322956B233522956C27372294671E3822996E2539229367213A239F7C383C239C70243E229A6F253F229D752C4022976C2642229E78324322A18242
4422A3884B46239B6D224722A181404922A2813F4A229E73294B22A07A344D22A283424E22A282414F22A58B4F512396661C52228B581754239B6D20
552294641B57229B71295822996C215922A183435C229D752C5C229D752C5E228E5F1C6022996E246122976A206222996F2864239C742C652293651F
67229A732E6822966B236922956A226B229C7D3F6C229D83496E229C82476F229A7A3B71229C844D7222997C4073229674327522946E29762294702D
782294713179229475387A239472317C2293763A7D239372337F228D6827802392743781228E6D2F83228D6C2E84228B672686228B6B2F8822714614
89228B733E8A22886B348C228563268D238665298F22734A1490227F5C1F912282683393238369339522806B3B96227D622D97227D65339822775720
9A23785A239B22775C299C22765D2C9F22746136A023756135A122705D33A2226E5A30A422674E1FA52265491AA722635029A822604C24A9225D4B26
AB22533F1AAC2357431DAE224B3715AF22432B0BB022442C0BB223462F0DB3224B3612B5224D3916B6224D3D1DB82247310FB9224E3E1EBA224E3E1E
BC224C3813BD224D3916BF224B3611C0224C3611C2224E3D1BC322504223C4224F4020C6224A3512C72351462BC9224E3A16CA22514324CC23524629
CE224E3A16CF2251401FD023503C19D122534526D322503D1AD422472F10D522482E0DD722402409D822462B0CDA23503811DB234A300EDC224A300E
DF22523A12E02241260AE1223F2209E3224F3610E422462C0CE5223F2309E62243270BE8224A2F0EE923543E16EB22533C13ED22452A0CEE22462B0C
F022482D0DF122462B0CF222533B14F423574828F523482E0EF6224D3512F8224C320FF9234F3611FA224A300EFC2255401AFD22523A12FF22564421
0024895C1E01239971290324976D260523997634062497702A072498753308239776350A249674330B249067220C24936C270E24936F2D0F23906924
11249069251323845B1F1424875E1F16248A632217248E6D2E1823865E1F19238B692B1B2489672A1D248661211E238665291F2486652820237F591D
222384672F232383662F252483693427237F632C28248B66242A238F6F322B239270312C24936B272E248E621F2F2490641F30239A7B3B32249B7128
34249D752D3523996E2436249E762D38239B702639239E77313A249D72263C239C70243D24A078313F23A07C364023A17C3741239C71274323A0772E
4424A5854446239B6D2247239B6D214924A4823E4A2499681E4B24915E194D239C6F234E23A3823F5024A4803B5124A0762C5323814C1254248F5C18
5523A17E3A5724A0762D5824A78C505A239D71255B24A17B345D2492621D5E2393641E60239E79336124A07C376324A1803F64239C742C65249B742E
67249E7A3468249D773169239C79366B239A742F6C239C7C3C6E239A77366F2398712B7024946924722494692174239B824974239B82497623946B25
7724956C25792399824A7B249980487C23977F477D239372337F24916D2A80248D662382238A611F8324885D1B85238D6C2E86248861248724815719
89238965258A248761218C238561228D24896B318F23825E219023704613912370461192237750179424877343952486744697237F673598247F632D
9A247B5C249B247B5E289D24795E2A9E2478602FA024786438A12374643BA223715B2FA424715D33A5236A5428A62369542AA8246A5933AA2464522C
AB24625330AD23503B15AE2457492AB0244D3B19B1243D2308B224472F0DB424432B0BB524442C0BB62341290BB8243F2609B92447300EBB2349320E
BC244C3815BD234C3814BF244C3611C1234E3D1BC1244B3611C323514529C5234E3C1BC623514428C8244E3C1AC924504121CA24504223CC23524629
CD24524629CE244F3E1CD0244A3310D12451401FD224524528D424524120D62442280BD7244D3510D9244F3711DA244B310EDB24472C0DDD24523A13
DE24402409DF243F2309E1244D3410E22444290BE424462B0CE62345290BE724533B13E924503712EA244F3610EB2444280BEC24402409EE233F2209
EF234A300EF023482D0DF224564421F32355421DF5244D330FF623472C0CF824503711F9234F3611FA23543D16FC2456421EFD24574725FF24543E16
00258F6321022597702B03259C7A380425976E2606259A7937072597702908259875320A259774310C258F66230D259167220E25946F2D0F25947231
1125926D2B1225916C2914258F682415258C6421172589622218258E6C2D1A25845C1D1B258A67281C2589682C1E258661211F258763242125886C34
2225815C1F242584672E252584672F26257B55202825906A2729259574362A258D62212C2590631D2E25733E0E2F25996F2730259F803F31259B7025
34259F7932352597681E372593621C38259C6D2139259B6C213A25A179303C25A1772D3E25A2782C3F25A88B4D4025A686444225A88B4C4325A78948
4425A5823C4625A786444725A98D4F492593621C4A259A691D4B259D6F244D259A6A1F4E259A691F5025A37C345125A47C3253258B58185425905D18
55259B6B1F57259C6B1D58259B6E255A259D70265B25A381405C259E752D5E2597671D5F259B6D216125A17B3462259E722664259B6D1F6525A28243
6625A3864768259C71276A25A07F3D6B259E78326C259C732B6E2598702B6F25996D2271259D7C3B722599722C7325966B22752594671E77259C7F43
7825966F297925956C257A259773307C259673317E25977A3E7F25977A3F8125926D298225906D2E83258B601B84258A5F1B8625835D2487258B6A30
89257D50148A258359188C258258198D25693A0C8F2564340A90256E410F912563340A93256F451194257D561A9525856B369725846D3A9825836A36
9A257955199B25714A149D2578571D9F25795E2BA02575561FA125755926A225765F2FA425725929A525736138A6256E5627A8256A5326AA25675126
AB2565522AAC2563522DAE2560573BAF25584825B12547300EB225402709B42547300DB525462E0CB6253C2208B82542290AB9254A330EBB25442D0C
BC25483211BE25473110BF25493412C0254D3814C225442B0CC325462F0EC4254F4021C6254F4122C825504121C825504121CA25504121CC25504122
CD25514528CE25514426D0254E3914D225503F1DD32551401FD425513F1DD625503D1AD725472E0DD92542270ADA25472C0DDB254E3510DD25402309
DE25402409DF25513811E12543270BE2253E2208E42543280BE5254D330FE72555401BE825503812EA2543270BEB253F2309EC25462B0CEE25523A12
EF25533C13F125564421F225533D17F4254D330FF5254B310EF725543D16F82555401AF925513912FB25564420FC25584A2BFE25553F18FF25554019
00269E7C3A01269A732D03268B5E1F04269A7735062698702807269B7B3A09269976340A2797702A0B279875320D279877370E26946D291027946F2C
112695773B1326916B2714268F682415268C642217278E6B2C18268C662319278D69281B278C6A2B1D2689672A1E2789662820268763242027866020
2326825E1F2426815C1E25279372342626916F3028278D5F1C2A27936A292B27986D252C279C75312D267B47122F26966B2630269E783132279F7A37
332799691F352794621B36279D6D203826A2782D3926A47D363A26A37B323C27A67F353D26A174283F26A3772A4026A47C334126A57C324326A68038
4527A3762A4626A57C3248277F460F49268D58164A269D6D214C26935F194D26834C114E268E59175027854D125127905B175327A988455426A17324
5527A6813B57279C6A1D58279461195A27854E125B2694621B5D27A6813A5E268C591960268D5A176127A6833E6326A0762B64279D70266526A0762B
672693631C6827A0752A6926A486486B269F79316C279F762C6D279D742C6F269B6F247127996C2172269F814373269C763075279C763076279B722A
7827A28C5679269B7C3D7B279D7F417C279C7F427D2797702A7E26997A3C80269573348226926D2983269471318426916B28862694783D88268A601C
89268760228A27885E1C8C278459198D27865B198F2768370B902668390C922663340A93276E400F942661330A96276032099727764D14992787713F
9A27846B369C267C5C239D277B56199E27724B14A0267A5F2CA127734F17A226755620A42774541DA527776133A726726037A827725D31A927746845
AB276F623EAD2767532AAE26635634AF26615536B126533E19B226402709B3263D2308B527432B0BB627422A0AB826452E0CB926452D0CBB274A330E
BC26452D0CBE27442C0CBF264B3510C027422A0BC2264D3B1AC32647300FC42649330FC62752492FC826504427C826504427CA26504326CC274F3F1F
CD27514528CE27514325D026504122D126504020D3274F3B17D427514324D6264D3712D7274C3612D926462C0CDA274B320FDB26503812DD2642260A
DE264F3610E02642270AE127472D0DE226462B0CE427543E17E527543E17E726503711E827462B0CEA27482D0DEB27462B0CEC26482E0DEE2755421D
EF26564421F1264C3311F226452A0CF426492F0EF527543F17F727533C14F826503813F927584929FB27543E17FC26553F18FE26543E17FF274F3712
00289E77300128A1824303289E7C390428956A25062891662307289C7A37092899742F0A289A79370B289770290C289875330E289774320F27936C26
1128936A25122894702D1428936F2D152890692417288F69261928835B1F1A288C66251B288E6D2E1D28835B1E1E28835B1E20287B521B2128845E1F
22288763242428967C43252898793B272899793D28289A722B29289E7C3B2B28A1803D2C28A079312E28814C132F288C591830289F7225322899681D
342798681E3428905C183628A6823B3828A8843D3928A578293A28A2772E3C289C6B1F3D28935F193F278952144128935F194128935F194327A06F20
442895611B462881481047288C561649289E6B1D4A289D6C224C289C681C4D2898641A4E289D6A1E502898631A5127905B1752288D57155428A27427
5627A1712356289B691F59289A681E5A289C6B1F5B28905B175D28A67F365E289D6E245F279C6C1F6128A57E3562289C6C2064288B56156528AA9053
6727A3803B6828A17A316928925F196B28A0772C6C28A0762A6E278F5E1A70289C71277128A07C3672289D722874289C6F2375289B6E2276289C742B
7728A2894E79289E7E3E7A279B79377C2899722C7D28976D247F28956A218028966E288227946E2A8328977535852895712E86288F65208728936D2A
89288B5F1C8A28885C198B288F69248D288E6A298E28845B1C902881571A91287C51189328784E189428794F1795275E2E08972871461198287E5618
9A288260249B288367329D287E5E269E28694010A0287A581DA128795921A3287A5E2AA428775922A528785F2DA728755E2FA828756034AA28705728
AB28716038AD286C5931AE2869562DAF28654E24B028604517B2285E4B25B4284B310DB528442C0BB628422A0BB82841280AB928402609BA2841290A
BC2841290ABD2841280ABF284B3715C0284D3A17C1284E3C1BC3284C3712C528493210C6284F4224C728504325C9284F4020CA284E3C1ACB284F3E1E
CD284E3C19CE28504224D0284F3C19D1284F3E1DD328514324D4284F3C18D5284A3411D7284F3B16D82842290BDA274B320FDB284B320EDD284A300E
DE2844290BE0284A300EE128482D0DE2284B310FE428543D16E628452A0CE728452A0CE8283F2309EA284B310FEB28513912EC28533B13EE2854401C
EF28462C0DF1284C330FF228482D0DF42855401AF528513912F62855411DF828584B2CF928564420FB28553F19FC28543E16FD28503812FF28574726
00299D732902299F7D3A0329A08040042AA1824306298C5F1F07298A5D1E092A98722E0A299870280C2998712B0D299976340E2997732F102A987736
112A9876361329946F2C142A946E2A152A9575351729906A2518299069261A29845C1F1B298C67271D2A8C66231E29845C1E1F29855E1F21297C541B
22298E6E30242A895A1B25298B5D1C272AA4884A282AA17C372929A17C372B29A585442C29A584422E297E47112F299B6A1F302A9A681D32297F4711
342999671C3529A77E333629A986403829A982393929AD8F4E3A2AAA81353C2AA97F333D2AAC873E3F2997621A402AA473244129945F194329905A17
44297E440E4629A27020472AA472214829A06D1E4A29A778284B29A677284D299C681D4E2A9E6A1D5029885115512A8D5514532AA16F205429956019
55298E57155729925C17582AA16E1E5A299F70255B2A80460E5C29A578295E2A99692260299B6A1E6129925D18632AA4752664299F70236529AD975E
662AA67C306829A57F376929A47B316B2AA273246C29A073256E29A27B326F299D6F22702AA27B3272299F732873299F762C75299C6F2276299D7227
772AA07B35792A9F79327A2AA07E3B7C299C7B397E2A9B732B7F2A9A71298029956920812994671D832A9A7736842A966E288629946F2B872A91661F
89299574358A29926F308B298558178D298B611D8F298E672390297547129129784A129329885F1B942A7C501795297A4F1497296C3E0E9829784D14
9A297C54179B2A815A1A9D2A7F591A9F2A6C4210A02A7A5417A1297F6430A3297D622EA4297B5F2BA5297A602DA629785E2BA829765E2EAA29725A2A
AB2A71521CAC2A725A2BAE296A5223AF2A6C5427B129655129B229614B22B329604F2AB52950360FB62948300EB82941280AB92A452D0CBB29402709
BC2A442B0BBD29432A0BBF29432B0BC02947300EC2294C3815C3294A3410C52A4C3815C6294A3411C7294F4021C9294E3D1BCB294E3D1CCC2A4F4020
CD294F3F1FCF29514629D02A4E3C1AD1294F3E1DD3294F3D1AD4294C3611D62A514426D7294C3714D8294A3310DA29432A0BDC2A462C0CDC29482F0D
DE2941250AE029492E0DE1294C320FE229554019E4294F3610E62942260AE72942260AE8294B310EEA2A564420EB2A574726EC29564421EE2A4F3610
F0294A300EF1294D3410F229543E17F429503813F52A584B2BF629564522F82A554019F929543E17FB2A503813FC294F3712FE2956431EFF29543D15
002B9F752B012A9D7328032B9D7329042B9D752D062BA08040072B9E7C3A092A98722E0A2B8C60200C2B9970280D2A9A77350E2A97702A102B997634
112A987636122A95712D142B926924152A957535172B947435192B906A261A2B8F68241B2B8C65221C2A8D69291E2B8862221F2A876020212B987737
222B9A7735242B9B7735252B9F762C262B9B6E23282B9C7027292AA5894C2B2BA67F382D2B98651C2D2B98651C2F2A905D1A302A9A681D322B99671F
342BAD8D4A352AAC8A46362BAE8D49372BA97D2E392BAD89413B2AAD8B453C2BAF8E493D2BAD873D3E2BB08F4B402AA47324412B9B661B432B98621A
442B9C661B462BAA7D2F482BA77625492A9F6C1E4A2BAD863B4B2BA87A2B4D2BAE8A414F2B99651E502BA16E20512B9C671B522BA4772E542BAD883F
562BA77727572B98651F582B9E6B20592BA6792C5B2B9661195D2BA574235E2BA77C31602B925C17612B956019632BA87D30642BA77D30652AA98742
662BA27222682BAA8A476A2BA171216B2BA070216D2BA57D336E2BA6833D6F2BA78744702BA47B31722AA0752A742BA27A31752BA1782E762BA17B36
772BA17A34792BA385467B2BA1803E7C2B9E7A377E2B9E7C3A7F2B9B732A802A9A742E822A987028832B966B23852A976F29862B9E844B882B956E29
882A93681F8A2B8B5D198C2B8D611C8D2B906D308E2B8153188F2B895C19912B83571A932B815516942B865E20962B876020972B8B6A2D982A65360B
9A2B7245119B2A815A1A9C2B7C52169E2B754C13A02B714813A12A6F4612A22B724A13A42B7A5821A62A7A5E29A72B7B612DA82B7A602DAA2B765924
AB2B776133AC2B755E30AE2B71592AAF2B6C4F1CB02B6E592DB22B5D3D11B32B4E2C0AB52B604A21B72A524223B82B513A13B92B462E0DBB2B402709
BC2B432A0BBD2B391F06BF2A402709C02B432A0BC12A462F0DC32A4F3F20C42B4C3917C62B4C3712C72B4A3411C92B4F4122CA2B4D3B18CC2B4D3914
CD2B4E3D1BCE2A4E3D1CD02B4D3A17D12B4E3A17D22B4C3713D52A4F3B17D62B4D3711D82B3E2409D82B3E2409DA2B4E3710DC2B3D2108DD2B402509
DE2B452B0CE02B543E17E12B503812E32B42270AE42B3F2309E52B462B0CE62A462B0CE82B554019E92B55421DEB2B462B0DEC2A4A3111EE2B472D0D
F02B55401AF12B503812F22A533C14F42B574928F52B554019F62B543F17F82B564522F92B4F3612FB2B564420FC2B543E16FD2B55411CFF2A553F18
002C9E762D022C9E7328032C9D7125042C9D7328062C9E7831072CA18243082CA082420A2C8E62210B2C86571C0D2C9A76320E2C986F270F2C9B7938
112C997633132C977431142C95702C152C8F6622172C946F2C182C93702D192C926C291B2D916A251C2C8D65221E2C855D1E1F2C8C6624202C96702B
222C91631F242CA07931252D9A6C25262C92611C282C95631E292CA37B342B2CA8833B2C2DA67F392E2D99651B2F2CA9843D302CAB8439322CA37326
332CAA8134352CB29859362CB0914E382CA87B2D392CA674233A2CA472253C2CAF883F3D2CAE85393F2CAF883E402CB08C44412CB08A41432CA57220
442C9B651C462C9D691F482DAA7A29492CA471204A2CA472244C2CB1904A4D2CAF873C4F2CAE863A502CAB8035512CA77726532DB39450542CB08F4A
562CAE8940572CB19250582CAB853E5A2DAA79265C2CA371235C2CA371235E2CA5782E602CA57526612C9F6C20632CAB843B642DA77725652CA77C30
672CA47425682CA78037692DA7792A6B2CA5792D6C2CA272226E2CAA8C4B6F2CA57B2F702CA47A2E722CA6833E742CA27A31752DA88947762CA37E37
772CA4803B792DA381417A2CA0782E7C2CA282407D2C9F782F7F2CA6925C802CA2874A822C997433832C9D7B38852D9C752E862C9B7734872C976E27
892C956D288A2D9A78368B2C946D278D2C9674338F2C926B27902C875A18922C865A18922C865A18942C7B4C13962D72410F972C825819992C8E733B
9A2C87601F9B2C825A1A9C2C845D1E9E2D794E14A02C6D4210A12C734A13A32C6E4511A42C724A13A62C775217A72C7B5B23A82C7B5D27A92C785B26
AB2C7B693EAC2D74541EAE2C725929AF2C70592DB12C6C5221B22C6C5629B42C634A1DB52D5E3E11B62C5B3D11B82C4D2F0CB92C533B14BB2C3D2308
BC2D3D2308BE2C3F2609BF2C462F0CC02D4B3613C12C462F0DC32C3D2408C42C422A0AC62C4C3713C72C4C3713C92C4E3C1ACA2C4D3916CB2C4E3C1A
CD2C4E3C1BCE2C4E3D1CD02C4C3611D12C4F3D1CD32C4E3B18D52C514325D62C50401FD72C462E0DD82C3F2509DA2C503D1BDB2C4F3B17DD2C4F3D1B
DE2C503A15E02D4E3712E12C4C320FE32C41240AE42C482D0DE52C472C0DE72C523A13E82C564420EA2C472D0DEB2C4D330FEC2C4C320FEE2C543E18
EF2C543E18F12C564421F22C574624F42C543E17F52D55411CF72D523B15F82C513913F92C564625FB2C55401AFD2C543E16FE2C554019FF2D564421
002D986922012E92621F032D9F762C042D9B6F24062E9C7025072E9D7328082E9E762D0A2EA082420C2D86571B0D2E8C5F1F0E2E8B5D1F0F2D976E26
112E99722C122D97712B142D987634152E987432172E967331182E946F2A1A2E9575351B2E95773A1C2E926E2B1E2D906E30202E986B24212E9E762F
232E9D6E21242D8F5D1A252E8A5516272D915D1A272E9E6D1F292E9B681E2B2DAB863F2C2E95611C2D2E97621D2F2EA57425312DA37325322DAD8840
332EAE863A352DAE883E362EB0893E382DA47223392EB3914B3B2EA36F213C2EAC7A263E2DAD81323E2EAA7824402EAE7F2C412D9D661B432D925A18
452DAD843A452EA97623472EA97623492DAA7C2D4A2DB0893E4B2EAC7F314D2EA16D214E2EAF8333502EB08536512DB0883C532EAD8336542DB2914C
562DB08A41572DAC7E2D592DA776275A2EA473265B2DA573225D2EB08C435E2EAD81325F2DAA7D2D612EB1924E622DA97D2E642EAE8940652EAD863B
672EA67626682DA67B30692DA7792A6B2DAA87406D2DA77D316E2EA2752A6F2EA47423712EA37423722EA88137742EA57A2E752DA88947762DA5823C
782DA1772B7A2EA075297A2D9A6B217C2EA2792F7E2DA488497F2E9E7225802DA1813F822E9F7933832D9F7D3A852E9F7D3A862D9E7F40872EA08447
882E9E7D3C8A2E9B78358C2D9469218D2D96702B8F2E8D5F19902E91661F922E8B5E1A932D7C4C13952E7E5014952D805215972E764610982D8B6D35
9A2D825A1C9B2E7E54189D2D7D53169F2D7B5115A02D64360BA12E7C5316A32D744B13A32E7F591CA52E7B5417A62D775117A82D704913AA2E7A5A20
AB2D75531CAC2E6F4A14AE2E60390DAF2D664211B12E654313B22E5D390EB32E5B370DB52D5E3E11B62E604112B82E54350EB92D53380FBA2E52350E
BC2D3D2308BD2D462F0CBF2E4A3410C02E4D3C1AC22E4C3916C32E4A3513C42E48310EC62E504326C72E4E3D1CC92D4D3915CA2D4E3D1CCC2E4B3510
CD2E4C3713CE2E4D3A17D02E4C3713D12D49310ED32E4F3D1BD42E4F3D1CD62D50401FD72D4C3611D92D4D3A18DA2E4D3814DC2D4C3613DD2D42290C
DE2E4F3D1DE02E4A3211E12E452A0CE32E523A12E42E543E16E52D523A12E72E482F0FE82D4F3813E92E4F3610EB2E523B14EC2E55401AEE2E564421
F02E574826F12D584A2BF22D564523F42D553F18F52E503813F62D4F3712F82E554019F92D543E16FB2D543D15FC2D55401AFE2E584A2BFF2E574624
002F845118012F7E4A16032F966821042F966923052FA07A34072F9B6E24082F9A6E240A2F9D762D0B2FA182420D2F9E7B380E2F916522102F987330
112F9B7734132F9B7938142F98712B162F987431172F977432182F9672301A2F946E2A1B2F9574341C2F9575371E2F9F7E3B1F2FA07A32212FA68440
222F9F6F21232F96641D252F7E4510272F9A661D282F9B681F292FAB82362B2FA97A282C2F9B671F2E2FA977242F2FA87A2D312FB18D45322FB08A3F
332FB18C42352FAD7E2C362FB28D44372FAF8231392FB083323A2FA876273B2FAF85383E2FAD7B273F2FAF802F402FB18534422FA26D1F432F996119
442F955C17462FA67323472FAF7F2B482FB2883A4A2FB185344B2FAE81324D2FAB79264E2FB08230502FAE7E2B522FB08535532FA87524542FA7721F
552FAE843B572FAF812F592FB18C445A2FB390495B2FAA7B2C5D2FA673225E2FAD80305F2FAF8639602FB2904A622FB1924F632FB2924E652FB39959
672FAC8234682FAF8E486A2FA87C2F6B2FA071296C2FAA7F326E2FAB863E6F2FA98034712FA77D33722FA87E32732FAB8B48752FA5792B762FA47728
782FA98947792FA889467B2F9F70237C2FA37B327E2FA686457F2FA89055802FA4823E822FA27E39832FA07A34842FA4884B862F9F7B36872FA38C53
892F9E7C3A8A2F9C79358C2F9A78378D2F9469238E2F94681F902F8B5C18922F977C45922F977C45942F94702D952F875A18972F794A12982F805317
9A2F92753A9C2F825A1D9D2F8964249E2F88611F9F2F835918A12F7C5115A22F774D14A42F6F4410A62F764D14A72F704611A82F785117A92F734C15
AB2F6C4411AC2F6E4914AD2F755319AF2F6A4512B02F74551FB22F6D4C18B32F5B350CB52F5B380EB62F614011B82F512F0CB92F502F0BBB2F55380F
BC2F452608BD2F3E2107BF2F3A2007C02F422B0DC12F432C0FC32F4B3614C52F4F4021C62F4F4021C82F483311C92F4B340FCA2F4D3815CC2F4E3C1A
CD2F4E3C1ACF2F4E3D1BD02F4F3F1ED22F4C3814D32F4E3A16D42F4E3B18D62F4E3A17D72F452E0ED92F4A330FDA2F504020DC2F4F3E1EDD2F40260A
DE2F48300EE02F4A320FE12F503912E32F54411DE42F55421EE62F472D0EE72F4D330FE82F4B320FE92F4B320FEB2F543E18EC2F503813EE2F574928
EF2F574624F12F554019F22F543D15F32F503712F52F574624F72F55411CF82F543D15F92F55401AFA2F553F18FC2F564522FE2F564420FF2F543D15
00308D5C1D0131865319033084511904317E4A1606309E73290730A2813E09309C70250A319B6E240B319B6F240D30A080400E309F7E3D10308C5E1E
11318E622112309B793714309A763215309A77351730987430193096712C1A309066221B309067221D31A27E371E30A07D3B203195621C2131A5792C
2231915B1924308C56172531A372242630A06D202830AA7C2C2931AF883D2A31A672202C3196601B2E31B28B3F2F31A470213130AE82333231AF802C
3431B186383531AC7A263631B387383730B0812E3931B58F443A31B798523C31B07D263D30B38C433F31B3873741319C651E42309960194331A1691C
4531AE7B264630B388394730B284324930A671214A319358154C31B1802C4D31B385334E30AE7C265031B58E435131B4893A5330AB78255431AD7B27
5530A873205731AB77225830AF802E5A31B186365C30A16C1E5C319C64195E30B4934E5F30B28D446130AB7B286230AD7F2D6430B18F486530AC7E2D
6730B1914D6830AE863A6930A776256B30A777276C30AB7F306E30AE8B466F30A273277030AA833A7231AC863C7330A77B2D7530AE93557630A88136
7730A9843C7931A9833B7B30A070217C31915D177D30A5803A7E30A684408030A47E378130A78D5083309B6D22843092611A86309B6F25873194641C
89309F7D3C8A31A58E568C319D78338D3194651B8E308E601B90308352149130845417933197702A943092681F96308B601E973074420F98306D3A0C
9930885E1C9B309274389C319784529E3089601EA0307B4F14A1307D5215A2307F5617A4307C5317A531876427A7317F5A1EA830764D15AA317E581A
AB31795318AC316F4713AE30755116AF316D4612B130745520B2316B4612B4306D4C17B5316E4F1BB6316C4C17B83059370DBA3056360EBB3053340D
BC3050320CBE30523A14BE314C2F0BC130452D0CC230483210C33141280AC530442D0FC6314B3510C7304E3E1EC93041280ACB304E3C1BCC304E3E1D
CD304B3510CF314B3612D0304F3F1FD1314F3F1FD2314D3814D4304F3E1DD5314E3B19D7304E3E20D930442C0EDA304D3916DB314D3712DD3041270A
DE3142290AE030472D0CE13049310EE2304D3511E430533E19E530472C0CE730482E0DE830503711EA30543C14EB31564522ED30584B2CEE3055411C
EF30543F17F131503813F231574726F43155411CF530553F18F63155401AF831564420FA3056431EFB30584B2CFC30574624FD31543F18FF3055411C
0032946320013286531903318451190532824E180632814E17073195672309329D72290A319B6E240C329C70250C329C70250F31A080401032A0803F
11329E7C3A123299712B14319A742E1632976E2717329A7937183298712C1A329672301B329F79331C32A37E371E32A3782B2032A17022213297631C
2332A67524243298631D2532A97E342732AB823A2832AF83342932B18C412B329E681E2C328D52142E32B38C402F32B0812E3132B388393232B38939
3432B489393532AB76233632B17F293732B68D403932B791473A32B58A3A3C32AA75223D32AF7A243F32B2802A4032AC77254232995E174331A1691C
4432A873234532B28536483281420C4932985E194A32AC77244C32B9974F4D32B3832F4F32B07C255032B487355132B487355332B8964E5432B48736
5532B58C3E5632B489395932AD7E2E5A32B28A3E5B32975D175D32B38B3D5E32B3893B5F32B590476132B28A3C6232B187386432AF812E6532AE7E2B
6732B597556832AF85376A32B18D456B32B18E476D32B59D606E31AD85396F32AD84377132A675257232AD873D7332AD873E7532AF904D7632AF914F
7832B0985C7932AD904F7B32AB8B487C329D6B1F7E32A376287F32A3772A8032A57E368232A57E37833299681C84329D6F22863295641B88329C7025
8932A790578B32A284458B32A284458D3194651B8E3289571690327C491091327A460F93329C7E4094329B7C3D96328C5F1B97327E4E139932794811
9A32865A1B9B3295773A9C32926D2B9E3293783EA0328F6F31A1328E6E31A2317A5017A432896322A531876427A73288692FA83286662AA93285662C
AB32805F25AC3281642DAE3279571FAF3279561DB13278551AB232796131B332694513B5326F4D16B732654213B8325A360DB93256310BBA32492306
BC3254330DBE3253350DBF324C2E0BC032452709C13244290AC332442C0BC432432B0BC6323F2509C7324B3715C9324D3A18CA324B3613CC3240270A
CD324A3411CF324D3917D031452E0ED2324E3B18D3324E3C1AD4324D3A18D6314E3A16D7324E3A16D9323E2308DA3148300FDB324C3610DD31473010
DE3242280ADF323F250AE13249310EE232483010E4324C330FE531503811E732543E17E93256431EEA32584A2AEB32564523ED32553F18EE32564421
F03255411CF13255411BF232543F17F432543E16F532554019F63256431FF832584C2DF932574624FB32543D14FC3255411CFD31543F18FF3256431F
0034A4782A013392621F03338753190433865319063385521907348C5A1C09339465200A339466220B33A07A340D34A2813F0E339B6F2510339E7730
11349E762D13339C793714338D6020163484551B1733986F27183399753119339976331B33A27C371D339F71271E339A69211F33A16F2121339B671D
2234A370202434A9762425339E6B212734B184322833B79A592A33B085362B339C661D2C33AF81302D33B284322F34B68F423134B78E403234B3812C
3333B17F293533AF7E2B3633A974243833AD79263933AF7A243A33A36B1E3B339A611B3D33B585303F33A46C1C40339C62194233B3873A4333AE7822
4533A2691B463484440D4733894B104934B687324A33B587344C34B991444D33B27D244E339F651A5033AC77235133B3822D5233B68B3B5433BEA86B
5633A26C225734B68B3B5933B68E405933B68E405B339258165C34B48A3C5E33B388385F34AA75226133AC7A266233A978296433B185356533B18535
6633B38D436833B085366933AF812F6B33B087396C33AB7B296E33B496546F33AE83357134AD7F2E7233AD84387433B194537533AC84397634AE8940
7833AF92527934AE8B457B34AD8B467C33A77C2E7D339D6C207F33A374258033A986418233A67F36833497651B8433A47C328633A2782E8734A5833F
8833A3803C8A34A3803B8C33A283428D33A17F3C8E349D72289033996D229134996D229333966C2595338E601C95338E601C973383521599338A5C19
9A339168239B339572329C3497783A9E349473349F33937438A133937942A334927840A4338E7035A5348E7137A634907A47A83489682AAA3386682E
AB3385672EAC33846830AD34836429B0337A5921B134765118B23374521DB4347A5E2AB534765824B734552D0BB833674512B933624010BB335F3E10
BC3353300BBD3357370FBF3351320DC13346290AC23450340EC3344C3310C4334A3616C63342290AC73342290BC934442C0BCA334E3E1DCC334A3310
CD3341280ACF334D3915D0334F4122D23447300DD3334F3E1DD4334E3D1BD6334F4021D8334D3914D9334D3C1CDA33462E0EDB334A3411DD334C3613
DE334E3B18E0334D3918E134514121E23342290BE4334B320FE5334E3611E734574624E834574726EA33543E16EB3454401AEC33543D16EE3455411C
F03355401AF03455401AF234554019F433553F18F53356441FF634564522F834543D15F93455411BFB3355401AFD3355421DFD3456431FFF3356431F
00359B6D250135A3762803359D6F250435905F1E063585511907348C5A1C08348350180A3489571B0C359364200D359466220E35A07A3410359B6E24
11359C70251334A0803F1435A18243153492672317358C5F1F19359D732C1A35A8853F1B35A982391C34A881371E359F6C1F1F349A651D2134955F1A
2234A370202435A26D1E2535A16B1E2635AF802F2734B184322934B187392B35B589382C35B487352D35B68B3B2F35B78E3F3035B78E3F3135BB9850
3335B9934735359C621A3635A36B1E37359F651A3935B689363A35B484303C359A601A3D359154153F348C4E114035AC76244134B689384334A46E23
4434915313463583410C47359E641B4935B98E3D4A34B5832B4B35B686304D35B480274E34B27F275035B6852F5235A56C1E5235A56C1E5435B48330
5634B586315735B586315935B891445A34B790445B35B78F415D35AC77235E35AB75206035B790446134B48B3C6235B07F2B6435B07F2B6535B7944C
6635B58D416834B38B3F6935AC7A266B35B083316D35B085356E34B18B406F35AF82327135AD80307235B18A407334B7A46C7535AF883D7635AD8234
7835AA7B297934AE8B457B35AD873D7C35AA843B7D35A7792A7F35AA82378035A983398235AA8A48833497651B8534A3792E8635A47A2D8735AC955C
8935A88B4C8A35A5833F8C35A3803B8D35A0752A8E349D722890359C712791358B5A17933595681F9435996E24963575400D97358553159935825116
9A358D611D9B35946A229D3497793D9E35936E2C9F35936D2AA135937537A23492773DA434927B46A6358E6F33A7358C6D31A8358E733BA9348B723D
AB348A7340AC3589713CAE35856932AF35866D3AB13580622AB2357B5920B435744F16B534765824B634613C13B735775B27B93459330BBB35684715
BC355B370DBD3559360DBF345F441AC0355A3B11C23450340EC3354A2D0BC5354B3714C6344D3D20C8354C3B1BC9353E2408CA354A3512CC35432B0B
CD3449320FCF344D3B18D0354F4021D1354F3F1FD2354D3B19D5354D3B18D5354D3B18D7354B3410D83447300EDA34462D0CDB354E3C1CDD35504122
DF3548300EDF3447300EE1353D2208E3354F3D1DE434503D1BE535503A14E73555421DE834574726EA34553F19EB35513914EC344F3712EE3555411C
F03555401AF135553F19F23556431FF435574725F53555401AF73555411CF835543E17FA3556431FFB3555421CFC3455421DFE34574623FF34554019
0036A882380136A67D330337A2752A0437A17326063693621F073691601E09368653190A378653190B368451180C367E4A160E36996B230F369C7127
11369E742912369B6F2514369E762E15379E762D17369D7A361936A8843F1A36AA87401B37935E1D1D36A574241E36A5732320369D681E21379D651C
22379A621B2336A56F1F2537AD7C2A2736A36D212736A36D212936AA76252B36AE7C2B2C36B994492E36B689362F36B78A383136BC9B523237BE9E56
3336B4832F3536B183353636A9701E3736A1671A3936B079243A36BC974C3C369254133E36B17B243F36AC76234036AB74234236BA8E3B4336A76E1F
4536995C164536995C164836C0A25D4936BC95484A36BB93454C36BB93454D36BA8F3D4E36B98C3A5036A46B1D5136AA711E5336B88A375436BC984E
5636BB95495736B88C3A5836BB984E5936BFA6655B36B584305D36AC75205E36B27D255F37B586326136BA9A546336B384306336B384306536B58B3C
6637B791466836B692486936B48A3D6B36B58E436D36B185346E36B2883A6F37B6934C7136B28A3E7236B495507436B290497536AD7E2C7636AD8233
7836B18E477936AC80307B36A676267C37A170247D36A676267F36AB843A80369C691D8236A170218336A9843B8536A5792C8636A375268836AB8F51
8936A889478B36A684418C369F71248D36A175298F37A1772E8F36A27F3A91368F5D1893368A5817943695661E9536804C12973778420E993692641B
9A36976F299B369977379D3699793A9E36987A3D9F36997E44A136998450A23697804AA436927437A536917439A7368F7034A8368D6E32AA368D733D
AB368E7B4AAD368A7340AE368A7443B03785662CB136836731B23681652EB436785318B5366B4311B73676551CB73676551CB936735219BA3677643A
BC366D4E1ABE3658350DBF365D3C0FC036654715C23660481CC3365F4B23C53656431EC6364F3E1DC8364C3815C936472F0DCA3640280CCC36462E0C
CE36391F06CF3642290AD0364A330FD23651482ED3364F4122D436483210D5374C3815D7364A3410D8364B340FDA36381D06DC3648300DDD364B3510
DE374E3A15E0363D2208E1363A1F07E3363D230AE436472F0DE636503C18E73654421FE936503711E936503711EB3655421DED3655401AEE36543E17
F036564421F136564420F236584B2CF436543C14F537543E16F63655411BF83655411CF93655411CFA3656431FFD3655411CFE3756431EFF36543F19
0037A9833B0238A87F330338A67C2F0437A173260638A27527073793631F08389D6F250A378653190C378B591C0D388B591C0F387E4A16103887551A
11379F793313379B6E2414389E742915389B6F2416389263211838A77B2F1A3895601C1B38AF883F1D389B651C1E37A36F201F38AD7E2D21379D651C
2238A26A1D2338A0681D2538B488392637B691482838B688342A37B689372A38B5822A2C37AE78242D37B480272F38BA90403037BE9D563237BE9E56
3337B78B3B3537B27F2D3637AF7D2C38389A601D3937B588393B38B6832E3C37A770243D37B989323E38BE95464038A972254137B7842C4337B6822C
4538BA8A334638C1A0584837BB8E3B4938BE96484A38B8842C4B38B787354D37BC94454E38A86E1C5038AB711E5137985B155337B98A365437C1A664
5638C0A05A5737BD994E5838B889355938B37E285B38BC974B5D38B7862F5E37AE78225F37B586326137B992456237B27D246438B3812C6537B79043
6638975D1A6838A670206937AF7E2A6B37B58C3E6C38B68F426E37B7954E6F38B7954D7038B6944C7237B38C417338B38C407538B28B3F7638A87524
7838AA77237938AF86387A38AE85387C37A170247D38B7A36A7F38B08F498038AF8F4A8237A980338338AC863D8438AF92518637A5792B8838AB8A47
8938A985408A37A67F378B379F6F218D38A071248F37A1772E9038A2792E923894621A93389C6E2194389F772F9638753D0C9738834F1398387A450F
9A3798722D9C389B77349D3797722D9E37987736A03891661FA13796783AA237977C43A337947537A5388B611EA6388E6623A838907134AA37907844
AB37907C4AAC388D723AAE3788692EB038866529B03785662CB237846933B338815F21B5387C581DB7377F6B3FB838745019B9387A5E29BB38775C28
BC37745B2BBE375A360DBE386E4F1CC03857330CC237624414C337624B1FC5375E5130C6385A4319C7374D3915C9384B3510CB384B3713CC374A3511
CD383C2208CE37422A0BD038493311D13848320FD3384E3D1DD5374C3815D5374C3815D7384C3510D8374D3C1ADA3740270ADB38432A0BDD3848300E
DF384E3A18E0374A330FE137381C06E23742280AE4383C2107E63748300EE638462D0DE8374E3612EA3855401AEB3755411CEC3855401AEE37554019
EF38584A2AF137574624F23855401AF338554019F537543E16F738564522F73755421DF937574623FB38523A14FC37533C15FD37543F18FF38543E16
0039A6792C0239A982380339AA843C0439A77B2D0639A7813A07399D6E260839A377290A399666210B3993621F0D3987541A0E3989561B1039835018
1139824F1812398F5F1E14399F783115399F762D1739A97E301839A270231939A06C211B398C54181D39AA792A1E39AD79241F39AC78242139A97422
2339955A172339955A172539AF7B282739AF79252839BB94462A39B37F282B39B98A362C39BD984C2E39BA8E3C2F39C0A15A3039B27F2D3239B27C24
33399E641E3539985A153639B37E293839C19E543939BC90403A39BD903D3C39C19D523E39A66C1F3F39A86D1C40399A5B1541399C5E164339BD8E39
4439C3A5604639C3A45E4839C1A0564939B7832D4A39AB72204C39B47F294D399C5E164E39A96E1E4F39AA701D5139BD94455239BC91405439BC9140
5539BE984B5739B782275839B27C255939B8862E5B39BB91405C39BB94475E39BC94475F39BC974B6139BB93456339B88C3A6439B98E3E6639A26A1F
6739B589396839B68D406939B891446B39B9964D6D39B589396D39B589396F39B68F427139B58E427239B1812E7339B284327539AF802E76398A4E11
7839A16C207939B28B407A39B18A3F7C39B3924C7D39B2924C7F39B7A36A8039B08F498239B0904D8339AF8F4A8539A87B2A8639A97E2F8739AE8F4D
8939A77B2E8A39A9853E8C39AC90528D39AA8D4C8E39A8884690399F71239139A07225933998692194399D702496397E481097397C460F983971390A
9A399B722A9B39986B1F9D399D7D3E9E39936823A03996702EA13976440FA2398C5F19A439916821A539977D43A739906A25A8398F6A27AA3991753B
AB398E6E31AD398D6E33AE3987601EAF39876322B139896D35B239876B33B33984662DB539805D21B73979551AB8397E612AB93973511DBB397A602D
BC39775B27BD3972521ABF39746136C13958350DC239614012C3396A552AC5395D3F12C6395A3E12C8395A4B2AC939472E0CCA3949320ECC39452D0C
CD39462E0CCE393A1F07D03941290AD2393A1F06D339462F0ED4394C3A18D53951472CD7394D3916D839452D0CDA3940270ADB3948310FDD394C3611
DE394D3813E0394F3D1BE1394E3C1BE339432A0BE4393A1E06E5393A1E06E739452D0FE839503A13E9394F3812EB3955401AEC3956431EEE39574624
F039543D14F13955411BF33955411BF33955411BF53956441FF63956431FF83955411CF939503813FB39543E16FC39553F18FD39543E17FF39543E17
003A996721013A9D6D24033AAB863D053AA9833A063BAC8C49073AA9833A093BA885410A3AA477280B3BA274270D3A9464200E3A88551A103A8D5C1D
113B865319133A88561B143B9A6B22153AA6823E173AAA8239183A98621C1A3B9F691F1B3B9C651C1D3BAE7C281E3AAA75231F3BA56E1F213A9C631D
223BA1681D243AAD7B2E253BA2671B273AAF7822273AAF7822293ABC93442B3ABB8F3C2C3BC09D522E3BAB72232F3BB5812C313BBD903D323BAA701E
333BBC8D39353ABF984A363ABF9646383ABC8D38393ABE92403A3AC098483C3BBD8D383D3ABB8B373F3B935312403BAD7321413AAF751F433ABB8E3B
443BBE8E37463BB47D26473AC09645493AA5691A4A3AA4681A4C3A9A5B154D3AA86D1C4E3AB17821503AB8852D523BB27D2B533BC09748543BBF9442
553ABE9444573ABB8C36583AAD74205A3BB8842B5B3BBC92415D3ABC91405E3ABE9B50603BBE994E613ABB9142623ABB9243633AAC7420653BB98C39
663AB88A36683AB48330693AB78C3B6B3ABB9B546C3BB687336D3BB78B3A6F3BB89245703BB68C3B723BAB7623743BB08334753BAF7D29763BAC7824
783BB48B3E793BB6954E7B3BB79B597C3AB69B5A7D3BB699567F3BAE802F803BAE802F823BAD7F2E833AAA7D2E843AA06F23863BAE8941873BAB8134
893BAB853C8A3B9D6A1D8C3B9C681C8D3BA373248E3BA6792B903B96631B923BA98C4D933BA88B4A943AA1762B963B7A430E973B804A11983A895715
9A3B8957189B3B9F7C379C3B9B70259E3A9B7836A03B78440FA13A8E601BA33B966E28A33A96702BA53A95712FA63A916924A83A926F2EA93B937030
AB3A8E6A2AAC3A8C6726AD3B8B631FAF3A886322B03A8A6C32B23A8A723DB33B8C7746B53B866830B73B856F3DB73B856F3DB93B80642EBB3A775823
BC3A745119BE3A745723BF3A745928C13B76673FC23A5B380EC33A614113C43A5E3E12C63A5A3E15C73A604C23C93A553C13CA3A4E3711CC3B452D0C
CD3B432B0BCF3A3E250AD03B4D4024D23A432A0BD33A3D2308D43B442B0BD63A4F4020D73B4E3D1DD83B422A0CDA3B4C3610DB3A49320EDD3A4E3A17
DE3B4D3713DF3A4D3916E13B514325E33B48300EE43A402609E53A42280AE73A462D0EE83B4E3710EA3B523F1AEB3A564522ED3B543F17EE3A533B14
EF3B543D15F13A553F19F23B564522F33B55401AF53A553F19F63B543E17F83A544019F93B543E17FB3A543E16FC3A543E16FE3B564522FF3B564523
003C976420013C9F6E24033B9D6C23043C9D6C23063CA77B2D073CAA853D083CAB8A450A3B9F71280B3CA8843F0D3CA376290E3CA47A2F103C93631F
113C8F5D1D123C87541A143CA17124163C8D5518173C9C671F183C945B19193CA672241B3CA56E201D3CA46D1E1E3C9C621A203CB27F2B213C925515
223CB4812D233B975B17253CB98F41273CB7842E273CB7842E293BBC95472B3CBE96482C3CB07B2A2E3CB57E262F3CBD9140313CA66B1D323CB67E24
333CBF933F353CC29A4A363CC7AA66373CC9B374393CC6A9633A3CC39E513C3BBD8D383D3CB57D233F3CC29A4C403BAD7321423CBA852B433BC39D50
453BB98328463CBC872E473CB07621493CAE731E4A3CAE731E4B3CB77E234D3CB47B234E3CB17A28503CAF7621513CBD8C34523CBE903B543CC5A65F
563CB78026573CC09746583CC3A1575A3BB8842B5B3CBE93415C3CBB89315E3CBE9442603CB5822C613CBA8A35633CAC7422643CB6822A653CBE9B50
673BB88934683CB889346A3CB5812A6B3CA76E1D6C3CB78B3B6E3CB6842E6F3CB99042713CB07C26723CB58938743CB48531753CA0691F763CA1681B
773CA97423793CBAA05F7A3CB7944D7C3CB48D427D3CB38C407F3CB69957803BAE802F813BAB7C29833CB18D45843CB7A268863BAE8941873CAC8133
893CA87A298A3C9D6A1E8C3CA273278D3CA172268E3C9A671D903C98671F913CA57C32923CA27222943BA17427963C834D12973C7C450F993C7F4910
9A3C9B6F259B3CA17F3B9D3C9C732A9E3BA08346A03C986C21A13C9A722BA33C9C7D3EA43C9B7F42A63C96722FA73C967230A83C926922AA3B916F2F
AB3C927233AD3C8E6A27AE3C8C641FAF3C8B6320B13C8D7138B23C8F7945B43B886E38B53C886B32B63C897342B73B856F3DB93C7E5A1EBA3C7E5D23
BC3B78561DBD3C7A5E2ABF3C755722C03C73531EC13C72531CC33C6E5324C43C694916C63C6A5429C83C56370EC93C593C10CA3C5D4C28CB3C553F18
CD3B432B0BCF3C41280AD03C4A3511D13C4C3713D23C4D3B1AD43C3D2308D53C4B3715D73C4F4123D93C49330FDA3C4D3A16DC3C48310EDD3C4D3713
DE3B4D3713E03C4E3915E13C4C3816E23C4E3914E43C4A320EE63C48300DE73C4F3A17E93C524322EA3B523F1AEB3C54421FED3C543E17EE3C55411B
F03C564420F13C56431EF23C543E17F33C55401BF53C55411CF73C553F18F73C553F18FA3B543D15FB3C55421DFC3C564521FE3C584A2AFF3C584B2B
003EA47426023D996721033D9E6C23053D9F6E24053D9F6E24073DA17126083DA77C300A3DAA853D0B3DA77B2D0D3DA67E350F3DA37628103DA27427
113D93621F133D915D1C143D9F6D23153E874D14173DA87626183D8A4F141A3DA46D1F1B3E985D181C3DA36B1E1E3DAF7923203D985C17203D985C17
223D9F631A243DAC7321253DAC7524263DB7893A283DBD903D2A3DBF94412A3DBF94412C3DA4671A2D3DAD76272F3DB07622303EAC7120323DB17926
333DC39D4F353DC6A65D363DC5A257373DC8AB66393EC190383A3EC295423C3DBF8D343D3DC0923C3F3DBF8D33403DC09340413DAE7320433DA96C1B
443DB67D25453DA06117473DA86B1B493DAE721E4A3D9756134B3DA264184D3DA76E244E3DA4681F503DB67E26513DBF913C533DC4A054543EB57E27
563DBB862B573DBB872C593EBE8C345A3DBD903C5C3DBB882F5D3EC39F535E3DBE913D5F3DC09B4E613DBD913F623DBB8B35633DBB9040653DBC954A
663DBF9D54683DC3AC6C6A3DB889356B3DA972236C3DB78A396D3DB7852E6F3DB58632703DB98F3F723DB89042733EBC9951753DAF7E2C763E9B6118
783EBC9E5A793EAF80307A3DBEAC727C3DB6934B7D3DB48B3E7F3DB5924A803EB38C42823DB3914A833EAC7A26843EAD7F2E863DAC7E2E873DA77624
893EA97D328A3DAC863D8B3DAA7E2F8D3DAF92518E3DA78038903DAE9354913DA8823A933DA88541943DA47A2E963D804910973D773E0C983D824C11
9A3D97671D9B3E9E72259D3D9D72289E3E94651D9F3D96671EA13D9C7631A23D9D7C3BA33E976E27A53D8D5F1BA63D895B19A83E96702CAA3E875A19
AB3D93702EAC3E926D29AE3D7F5215AF3D8C6623B03D8C6624B23E8D6A2BB33D855D1CB53E876120B63D8B7542B83D836327BA3D82642CBA3D82642C
BC3D7B571BBE3D77541BBF3D7B612FC03E6F4A14C23D705321C33D70531EC53E705624C63D6B5224C73D604011C93D54340DCA3D5C4012CC3D543B12
CD3D4D3611CE3D452E0CD03D442C0BD13D4C3B1BD23D4C3712D43E493312D63E4D3915D73D4D3A19D93D452D0CDA3E4C3612DC3D4E3C1BDC3D4E3C1B
DE3E4F3F1FDF3D4D3813E13E4C3712E23D4F3D1CE43D4A3310E53D4A330FE73D41280AE83D4F3C19EA3E4B3310EB3E523F1BED3D56431EEE3E55401A
F03D553F19F13D55401BF33E554019F33D543F19F53D553F19F73E55411BF83D543E17F93D55421DFB3D574624FC3D574928FE3D584A2BFF3D574623
003EA47426013EA17024023FA47426043F95611F063F9A6721073E9C6B23093F9A69220A3EAA82370B3FA77C2F0D3FAC8A450E3FA9833A103FA88541
113F9C6E26123F9B6921143F97601C153F884C14173EAD7C2B183F8647111A3F8F52141B3FA1681C1C3EAA72201E3E9F641A203E9C6019213FBA8C3C
223E9D611A243F965818253EA2661A263FB47C23283EB67F28293FA2651A2B3FA4671A2C3EAD731F2E3FB57F2B2F3FB98125303EAC7120323FC08F35
333FC08F35353ECBB575363FC59C4B373FC7A255393FC08F373B3FC297453C3EC59E503E3FAA6C1C3E3EB98126403FA96B1B423FB67B21433FB47922
443F935111453F843E09473F904C0F493E9A5A144A3FB37B284C3FC2943E4D3EC297444E3EBC872E503EC39948513FC39744523FBF8B2F543EB57E27
563FC0913A573FC29745583FC196455A3FC298475B3FC0923C5D3FC198475E3FBE8D36603FB9852D613FBB8A32623FA16418643FB57E27663EBD913E
663FA3691D683FBB8D3A693F9455156B3FB57E246D3FB887336D3FB887336F3FB88730713EB78732723EBB964B743FBB964B753FB88C3A763E9B6118
773FB07A22793FB78C3B7B3FB790437C3FB488387D3FB17E267F3EB2893D803FB48B3C813FB18330833EAC7A26853EAC7B28863EAD8338883FA67322
893FAB80348A3FAF893F8C3EAE8B448D3EAD883F8F3EA97E30903EA77A2A913FA27020933E9E6D1F943EA17427963E9A681C973F99671D983F713609
993F8C58169C3FA4823E9D3E9A6D249E3FA17B339F3FA58A4DA13EA18548A23F834F13A43E90621CA53F91641EA73E936923A83F997634AA3E875A19
AB3E936D2AAD3E926D2BAD3E926D2BB03F906D2CB03F906D2CB23E8D6A2BB33F886120B53F8A6627B63F876324B83E876C36B93F846125BB3E805F23
BC3F805E22BD3E816B39BF3F7D612BC03F77551DC13F785820C43F6D4B15C43F6D4B15C63F5E3A0EC73E634312C93F5F3F10CA3F5E3F11CB3F51300B
CD3F593F14CE3F503610D03F493414D13F402709D33F4A330FD43F4E3C1BD63E4D3915D73F4D3D1ED93F4C3B1CDA3F4E3E1DDB3E48320FDD3F4D3A16
DE3F4E3D1CE03F4E3B18E13F4E3A16E33F4F3C19E43F514528E53F48310FE73E3D2208E83F3F2409E93F504022EB3F513E1CED3F503912EE3E55401A
EF3F533C15F03E533C14F33F543E16F33E554019F53F55401AF63E543E17F83F564523FA3F584A2BFB3F564523FC3E584A2BFE3F564522FF3F55421C
0040AB7E300140A776280340A372250440A4742605409F6D230740935F1E09409E6D230A409C6B230C409D6C230D40A77C2F0E40AB88421040A87F34
11409F6F261340A97A2C14409A631C1640AE7C2A1740B1843718407E3E0D1A409F651B1B409052141C40A0651B1E40C2A35E1F40BC8E392140C19A4D
2240BC8F3C2440B680292540BC8D3A2740A96C1C2840B37A2529409858152B409352122C408E4C0F2E40BA842D2F40C7A75E3140C59C4B3240C08C33
3340C08A2C3540C7A0513640C7A2543740CAAA613940AF75243A40C396403C40CCB26E3D40B981283F40B2761F40419A58134240A667194340924E10
45409C5A144640A464184740AE711D4940C6A1534A40C1933F4B40A5661A4D40BE86294F40B980265040A96C1B5140BA81255340B9842D5440C08D33
5541C9AA615740BB852A5841C08D325941BC84295B40BF8E375D40C298475E40BE8D375F40B67E256140B37D296240AC74246440B67F256540AC711D
6640AF76216840A96F2069409D60176B40AB711E6C40B7832C6D41B179216F40BB8E3A7140B889377240B5822A7340BC94457540BE9E577640BA9143
7740BB964B7940B4832E7A40B992457C40B68B3B7E40B17F2A7F40B489388040B690458240B590458340B7964F8440B48E448640B38E448840AF8436
8940A876258A40AD80308B40AD7F2D8D40A97D308E40AF8A429040AC843A9240A87F369340AA86409440A37222954097641C974097641C984080480F
9940925D189B4095631C9D40A78A4B9E40A6894A9F40A07930A14098681DA2408F601DA4408D5E1BA5408C5E1DA740A28E59A8409E8347AA4097732F
AB40926822AC40967331AE40947130AF40947537B040906822B240906F32B34091773EB5408D6F34B64081581AB8407C5316BA40835F22BA40835F22
BC40826227BD407B5518BF407D5A1EC0407B5920C1407D6432C340623B0EC4405E370CC6405D370DC8405C390EC8405C390ECA41563511CC40502F0B
CD40583B10CE40573E15D0404B3612D1414E3E1FD240462F0ED4404C3714D6404B3511D740483311D94041280ADA403A2008DC404B3613DD404C3815
DE404E3C19E0404D3B19E1404D3A16E2404F4020E440514324E5404D3813E7403E240AE8403E2308E94042290DEB404F3914EC40513C16EE40533D17
EF4055401AF140543D15F240543F17F340553F19F540574725F740574827F840584A2BFA40584B2DFB40564523FC40564522FD4055421DFF40574624
00419E6B220141A372260341A676280441A676270542A676280742A372250842A474260A419C6A220C419E6D230D42A272250F41A77A2D1041AA843B
1142B084331242A7762A1442A36D211541B0843A1741A1691F1842A86F1F1A42B681281B42AE75211C42B7832B1E42A96E1E1F42B57E282042BF913D
2241C39E5224429251122542AE721F2642AC6F1D2842A4661A2942B276202A41A6681A2C42BA88352E41B076242F42C4933A3142B97E243242C69943
3441C69A473541CBAE663641C9A75B3841C69A463941C495403B41C9A65A3C42B1741E3D42B3751F3F42A7671940429C5A1442419D5B154341965311
44419957144641BB832A4741C08F3B4942C492374A42C597414C41BE862A4D41BC82254F42C28C2E4F41C190385141BD85295341C3943D5442C28E32
5541C9AA615742BC84275842BA80245A41B277205B41AE721E5D41B67F295E42C59E4E6041C297446142B178266242BF8F386342C1943F6542AA6D1C
6642AF741E6842B47A216942A66A1C6B41B47C236C42BB8B366E42C3A55F6F42B8832A7141B6812A7241C2A6627342B781267442BC92417642BD9649
7742BD974B7941BA91437A42B787337C41B78C3B7E41B17D267F42BB9A528042BCA05E8241B183318342B68F428442A46C1D8642B8985288429E661A
8942AD7D2B8A42B085378B41AB7B288D42B0873A8E42AE84369041AC82359141A877249242A5732394419F6B1D9541AA894897419B691D99418D5715
9A42A67E359B419F70249C429C6C229E41A37C33A041A17C36A141A28343A242A48544A442966923A6429D7831A7419D7C3BA8419E7F41A941A08952
AB419A7B3CAC41987737AE42926821AF42967434B042977C41B2418B611EB342885E1DB5418C692AB6428C6D33B8427F5516BA417D5417BB42866529
BC41825E20BE4284672EBF42846B37C0417C591DC24179571BC3417C683DC4427A602FC642643E11C8416D5223C9416F582BCA42715E35CC4265491A
CD414F2E0BCF41543810D0414D330DD24148310ED342452D0CD442493412D6424C3814D7414D3C1AD8424E3C1BDA41472F0DDB424E3D1CDD41462F0E
DE414C3814E0424A3412E1424E3A17E3414A3411E4414A3411E5424C3714E7414B3512E84241270AEA414E3B19EB42524221ED414F3912EE41503A14
EF42533D15F141543E17F24155421DF441564521F541584929F742564623F841584B2CF94255421DFB4155421DFC41574724FD41574624FF42574827
00439C68210143945E1E024389511804439E6B220543A472260743A676280943A271250A43A474260B439C69220D4396621F0F43A576291043B28B40
1143B1822F1243A977291443A9732215439A601C1743B17B261843A0641B1943A86E1E1B43B781281D43AA6F1F1E43B076211F43B279252043BE9344
2243AF742024439452122543A061182743A6671A2843B57A212943A4651A2B43B074212D43B1741E2D43B1741E2F43C491373043C4943B3243BE8426
3343C593383543C9A2533643C79A453843C593393943CCA95D3A43CFB6723C43AC6D1B3D43B275203E43B77B2240439A561341439956124343A46418
4543C5943A4643CAA2514743C596404943C28C304A43B67A224B43CAA5564D43C79A444F43C5933A5043C79D495143C493395343C699445443BF882C
5543C392395743B176215843B3771F5A43BE8C355B43BB80235C43BA81255E43C59A485F43BF892B6143B57A216243C197466443A76A1C6543AF741E
6643A264186843B880256943B982276B43BB862B6C43BD8B336E43C29F546F43BE923F7043BC91427243BC91417443BC93457543B88A387643B8852D
7843B98B367943BC94467B43BE9E587C43BC974C7D43BA92447E43BB954A8043B689368243B68A3A8343B58A3B8443A9731F8643B1812E8743B18434
8843A771208B43B2883A8C43AE7E2A8D43AB7C2B8E43B086399043AF883D9143A5711F93439F6D219443A475279643A575269743A77B2D9943A8823C
9A43A77C2F9B43A67C2F9D43A57C329E43A37B339F43A17529A143A37E37A243A3803DA4439E742AA54398691EA7439A712BA8439F8347A94393641B
AB439A742EAD439B7C3DAD439B7C3DAF43956F2AB143957231B243926D29B343947538B54393763CB6438E6827B843744611B943774A12BA43845C1B
BC43805818BE43825F21BF43887241C143816631C2437F632DC3437F6735C4437E6736C643785A24C84372541FC943745D2ECA43705522CC436E5C33
CE435C3D10CF4362491DD0435C4419D24354401BD343483110D443432B0CD6434A3411D7434C3713D8434E3D1EDA434F4123DB434F4022DD43504224
DE434E3B19E0434E3D1DE1434F4020E3434E3B19E4433A1F07E643472E0DE743442C0BE84340270AEA4341280AEB43503E1CED43513E1AEE43513C17
EF43544220F143584A2BF243584B2CF343574827F543564623F643564522F843574624F943574624FB43564522FC43574928FE43584A2BFF43574928
0045955F1E01459B66210344945E1E054495601E054495601E0744A372260844AB7E300A45AB7E300B44A271250D449B68210E44935F1E1044B48B3D
1144B3883B1345B17C251444AB74231544AB74231744B7842C1844B27C261A45B27D2A1B44C3A1571D44A5681C1E44B57F2B2044A86C1C2144985714
22449F60182345B47C282545A05F172645A05F172845A05E162A44AD6F1D2A44AD6F1D2C44AE74262D449E5D162F44C79B453145BF86293245C48E30
3344C590343544C899423644C7983F3844CAA3523944CBA6573A44BF882D3C44BA7D223D459F5C153F459F5C154044944F10424488410A43449F5C15
4444C085264545B578234745C28C324945C389274A44C28A2C4B45CAA14F4D45CDAB5E4F44C5963F5044C79A445144D0B9775345C799435445B07421
5544C392385744B578205844BA7F245944B87E255B45BF892D5D45B377215E45BA80265F45C18A2C6145AC70206244BD85286445AA6E1D6545BE8C36
6644B880266844BB84296A44AC701E6B45AD72206C44B179246E45C299496F45BD892E7044B57D247244B7832B7444AF7A2A7545BC92437644BD9343
7845BA8A347A45BA8A357B45B07B297C44C1A7657D44BE9F587F44BA93478045AE79268245B687338344AC76228444B58B3F8645AF7C288844B08333
89459B62188A44B7954F8B45B287378D45B797528F45A471249044AD7E2A9144AC7F2F9344A776279444AB7D2E9645AB7D2D9744AF8F4C9845AA843D
9945A576269C44A57A2E9C44A57A2E9E44A37628A045A4792DA145976720A2458A5516A4448B5717A5448B5716A74495671FA844946620AA44966921
AB449D7D3CAC449E8042AE45976C22B04596712DB04596712DB245956E29B344947231B545998451B7448D6623B844764811B94465340ABB447B4F14
BC4487611FBD44876629BF458A7441C1448A7E56C24481642CC344826D3CC544806E42C6447C6432C7447B6637C945796436CB45745D2ECB44735F34
CD446F603BCF4452310CD044624B21D145624B20D34454411CD4444B3817D6444C3611D7444C3712D84548320EDA44504428DB454D3B18DD454C3713
DE444F4021E0444F3E1EE1444F3E1DE344504326E345422A0CE5443F2609E7443A1F06E8443F2509EA443E2409EB4451401FEC44503F1DEE44534322
EF44523D17F145564522F245564421F444564521F545574624F744574624F844564522F944564522FB45574928FC4555411CFD45533B13FF44523A13
00468E561B024596601E03469C68210446955F1E06469C68210745945F1E0946935E1D0A469E6B220B46A371260D46A575270E46AB7C2D1046B78C3A
1146BB93451246BA8E3D1446A86F211646B57E261746B37B241846BA88341A469454141B46B57B231C46A163191E469A59152045A1641D2146C9A65A
2245B076242446A261182546A161182646B377202846B87D222946AF711D2B45C094472C46B67C282D46B173202F46C89A423146BB81273246AF6F1C
3346B87B213546C898413646C8963A3746CEAA5C3946C79D4E3A46B97B213B46C38D313D46B87A203F46A765184046AB6B1A4146A867194345B57822
4446CA9E484646AC6D1E4746BB80254946C287284A46CB9F4B4B46C8953A4D46C692344E46CDA8595046C899405146C7963C5346C7973E5446C69438
5646C591355746C593395846C5943B5A46BB7F225C46C38E315D46C69B495E46B77C225F45C18A2C6146A8691A6246C59E516446C59B476646C08C30
6746B67B226846BF8B2F6946B37A256B46BD872B6D46BD89306E46BF8D346F46BB852A7146BB84277246B982267346BD8C337546C29E527646C3A35A
7746C3A35A7946C2A25B7B46AA72227C46BA91457E45A56C1D7F46B7832A8045AE79268246B27D268345B78D408446B5832D8646BA954B8746BB9B54
8946B1863B8A45955C198B46AE7B288D46B287398F46B2883A9046A975219146AF82329245B18B419446B18D459646AB86429745A87C309846AB8133
9A46AF93539B46AC8C4A9C46AB88429E45A47525A045A4792DA146A68038A3468D5816A445885314A546703609A746905E18A846885414A946814D12
AB467C4710AC46885718AE469E8042B0469C7D3FB1469A7B3DB24696712CB446957230B546947232B64695773BB746916D2BB946784B13BB4670410F
BC46815617BE4689682BBF468B713CC1458A7B50C24684662DC34688794DC445816936C646826F42C7467E6736C9467B6536CB46735622CB46735622
CD466E5220CF466C562AD04563491AD145624B20D3465D471DD44555482AD6464D3C1AD74646300FD8464C3610DA464C3813DB464E3D1BDD464F4122
DE4641280AE04649320FE1454C3612E246442C0BE446452D0CE5464A3512E746462E0CE84642290AE946371C05EB46504224ED46442A0BEE46493110
F046503B16F146533F1AF346574624F346574624F546564522F746584A2BF846584A2AF946574827FA4655401AFC46523A12FD46523A13FF4656431F
0047965F1E0147925B1C03478D541A05479D682105479D682107479B67210947945E1D0A489E6A220B47935D1D0D47A472260E47B3893B1047B98C3A
1147BD984C1247BA8E3B1447AC73221547AB71201647BB8A361847B279231A479A5A161B47BD91421C48AE721F1E47C194431F48C69A452148C49540
2247BE89332447A4641925478D470E2748B2741F2847BB7F232947A05D162B47CDA7582C48BF84262E48CCA04B2F48CDA5523148C68F2F3247BC7F22
3447C186263547C793383647C9993F3847CFAC5F3948B4751E3B47AD6D1B3C48B4741E3D48AE6D1B3E479E5A144047A361164147AD6D1B4347CB9F49
4547BD82264647C389294747C287284948C790304A47C38B2F4B47CCA14D4D47CEA95B4E47CEAA5C5048C48C2D5148C894375348C793365447C89840
5548CDA7585747C48C2D5848C89B455947BA7F255B47C28D325D47AF711D5E47B378246047AF721E6047AF721E6247B77E266447C28D316547C49641
6747C290376847C59B496947C498446B47BD85276D47C49A486D47C49A486F48AB6E1C7047BE8D367248B277207448C6A65D7547C6A9647648C39F53
7847BE913D7947BB89317B47BF98497C48B786317E47B17B257F47BE984C8048A56A1B8247B6852F8347B6832B8548B88B3A8647BB99508748B27D26
8947B589378A47B78E3F8C47AA74218D47A36E218E47B1812D9048A874239148B48C3F9247AD7B269447B69B5B9648A26E209747AB7B289847AF8A42
9A47AD8A469B47A57A309D48AD8A439F47AA863FA047A77C2FA1488B5414A2487D430EA447844D12A548834B11A6478C5816A847915F18AA47824D12
AB48885515AC47845114AE47997534AF479C7A37B1479B7A39B247966E27B447997B3EB54797783AB747947334B847927232B947906B29BB488D6A2C
BC4770420FBD47724410BF4789692DC048896B33C247876B34C34784652CC547857244C648826630C747806837C9487B5E28CA47795F2DCB47765B27
CD48664212CF476E582CD0486C5120D247655025D347614C22D4475E4922D647452C0CD7474C3612D9474C3713DA474E3C1ADC484E3F1FDD474D3B1A
DF4748310FDF4748310FE14741280AE247402709E447432A0BE647493210E747472F0DE9473B2007EA483B2007EB48462E0DEC474C3613EE474B330E
F0474B320FF147523F1BF247564421F447584A2AF548574725F647584A2AF847543E17F948543E17FB47533C14FC4755411CFE47564420FF47564420
0049A875260249A4712503499F6A22044897611F064999631F07489C672109499963200A49945E1E0B499964200D49B385340E48B3832F1048BB903F
1149BD913E1349B4802E1449A96F221548BD8C351748B47C281949BE8C361949BE8C361B489E5E171D49BB832A1E48C9A3551F49C89F4F2149B27623
2249C38E332449A9691B2548924D1026498F490E2748B2741F2949CEAB5D2A48C89D4A2C49CC9F492D49CA9A402F48CDA5523049C48A293249BF8324
3349C892343449C9963A3648C994353849C893353948B4751E3A48BF84283C49AA68193D48AE6D1B3F49A360164049C48A2B4148BE80234348C9983F
4549C78F304649BC81294849C589274849C589274A49BA7C214C48CA993E4D48CDA3504E49CC9F495049CA9B415148C894375348C793365449C89336
5648CA9C455748C999415849C899445A48A766195B49B67A235D49B87D265E48B579246048B477206149C799416249C18B2E6449C89B466549C69841
6749C390376849BE83246949B379256B49BD8A356C49B276206E49B0741F6F49BB82247149AF731E7249B2771F7449CAB2717549C9B06D7648C39F53
7749C198467948B9842A7B49AF75207C48B786317D49B8832C7E48A76D1D8049AB701D8248B580278349AF78228448B78A378648B88B388749B4802A
8949B78A388A48B891438B48B485328D49B07D278E49B284339049B488389149B897519349B48E439449B18D469648A26E209748AF873A9848B18D45
9A48A878279B49AC81339D49AE8A439F499A661DA0499B671DA149A67B31A349A0742BA449905D1CA64999671BA7499C6B1EA84994621CAA4877400D
AB49743B0BAC4895651CAE487A450FAF4893651FB1498C6021B2499B7937B34897702AB549987634B74987591AB848947537BA49916B28BB49917337
BC4982581CBD498A692FBF487F571AC048896B33C248886B33C348835F21C4487D581EC64986703FC84977541CC9487B5E28CA497D6534CC486C4916
CD48664212CF49745F33D04973643DD1486D5A31D3496A5932D449614515D5485B4216D74954401DD8494F3E1DDA48493411DC494F4224DC494F4224
DE494D3916E04949310EE149462E0CE249472F0DE448452D0DE6494D3712E7484C3612E949472F0DEA493A1F07EB49442B0BEC494B3512EE49472F0E
F049442B0BF148523E19F249513C16F348584B2CF549533C14F749543F19F84956431FF949564522FB4956431FFC48564421FE48564420FF4956431F
004A99631F014AA06A22034AAA7827044AA67325064A9F6B22074A98621F094B965F1E0A4A8D551A0C4AA573280D4AB5842E0F4ABE984B104ABD913F
114ABF9441124AB37C28144AB98127154AB47A23174AC08B2E194AC4953E194AC4953E1B4AAA6C1C1D4AB477221E4AC1892A1F4AC38E31214AAB6B1B
224ABB7E23244AB3751F254AAE6E1D274AB67922284ACAA2542A4AB2731E2B4AC38A2C2C4ACA973A2E4ACA983C2F4AC68F34304AB97C24324ABF8325
334ACD9D44354AC58C2C364AC0872E384ACEA24C394ACA94343B4AC185273C4AB677203D4AB2711C3E4AC2892F404AD0A957414AC8943A434ACEA048
454ACA9535464AC78D2B474AC99538494AC286264A4AC488274B4ACB993E4D4AD0A9584F4AC9973B504ACC9D44514AD0AC5E534ACEA552544AD0AD60
564AD0AC5E574ACDA451584AC9983E5A4AC388275B4ABA7C215D4AC48C2D5E4ABF872B5F4AC28E34614AC6953C624AB77D27644AC0872B654ABC8126
674AC38F35684ABC8226694AB1731E6B4AA464186C4AA768196E4AB67B216F4AB87D21714AB47A22724AB2771F744ACDBB7E754ACBB576764ABA8328
784ABA8327794AB278217B4AB57B227C4ABC8E3B7E4AB179237E4AB17923814ABD913F814ABD913F834AB57E23844AB47D24864AB3802A884ABA9040
894AB786308A4AB88C3B8B4AB991438D4AB78D3D8E4AB78D3E904AB79247914AB58B3C924AB48B3C944AB89B58964AB49047974AB8A062994AA77523
9A4AAE84379C4AA978269D4AAA7E2E9E4A9761189F4AAB853DA14AAB863EA24A925E1AA44B8C5615A54AA2762AA74A9F7124A84A79400DAA4A824C11
AB4A7A420EAC4A743C0BAE4A855113B04A895716B14A93651DB24A885819B44A8C5E1BB54A977331B64A9A7D42B84A8D631FBA4A8C611DBB4A805316
BC4A6A380BBD4A84591ABF4A927C4AC04A8B692AC14A8B6E36C34A835D1DC44A866528C64A815F23C74A856D3BC94A816937CB4A76551FCB4A76551F
CD4A76561FCF4A776439D04A725A2BD14A6D501DD34A6B552AD44A644919D54A644F26D74A523812D94A4F3E1DDA4A4E3D1DDC4A504327DD4A4E3E1E
DF4A4F3F1FDF4A4F3F1FE14A3F260AE24A41280AE44A4D3A19E54A4E3C1BE74A4E3C1BE94A452D0CE94A452D0CEB4A3E2408ED4A4C3611EE4A452D0D
EF4A3F260DF14A452B0CF24A513C16F34A533D16F54A543F19F74A564522F84A564421F94A56431FFA4A564522FC4A553F18FD4A564420FF4A574928
004B9C6520024B945C1D024B945C1D044BA57125054C9B6520074BA16C23084CA976270A4B925B1C0B4B925B1C0D4CBA8B360F4CC095430F4CC09543
114CC29642134BC49C4D144CAF7423164CC28E33174BC3933A184CC598431A4BC79C471B4BBD852B1D4CB87C231E4CC590321F4BC89940214BBE852C
234CBC8126244CC9973E254CC4913A274BC2892D284BC79641294BBB7D222B4BCA95372D4CC9902D2D4BCB993D2F4CB8781F304CCA973A324BD0A753
334CCC9737354BC18425364CB7771F374BD3AF60394BC990303B4CC081233C4BB16F1C3E4BC489293F4BCE9F45404CC08429424BC18425434CC98E2A
444BCE9F45454BC68B2A474BC99437484BBF81244A4CD0A7524C4CCFA34C4D4BC992334E4BC99231504BCB983B514BCEA44F534BC89335544CCDA14A
554BCC9F48574BCC9E46584CC994365A4CBB7E245B4BBB7E225D4BB97D265E4BC38A2A604CC69338614CC2882A624BBF8323644C9E5B14654CBC7F22
674CC48D30684CC69338694BC38F356B4BAA6B1A6C4B924D0F6E4BBC82246F4CBC8124704BC08D34724BC18E33734BC7A254754BC08F36774CB98025
784CC29643794BA96D1B7B4B9452127C4CAC701D7E4CB0761F7F4CAE7421804CB47C26824BB07720834CAE7420854BB8862F864BA86F1E874CBA8932
884CB7842D8A4BB17E2B8C4CBD9C538D4CBB974C8F4BB68A39904BBCA160914CB17D26934BBDA96E944CBCA465954CB28330974BB28C42994CB18839
9A4BB28E459C4BA16C1D9D4BAB7C2A9E4CB18E47A04B9D6B21A14C9D691CA24BA67729A44C8F5815A54B925E1BA74B713508A84C8E5A17AA4C9E6E1F
AB4CA27930AC4CA27A32AE4B71380AAF4B834F12B14C7C460FB24B79440FB34B7B4710B54C885817B64C946820B84C7F4E13B94C815114BA4B6D3A0B
BC4B6A370BBD4C8C672CBF4B937C46C14B8D7036C14C8B6727C34B835D1EC54B856122C64B825E20C74C805B1CC94B7E5B1FCA4B7E5F26CC4B795A23
CE4B785E2CCF4C785E2CD04B755E30D24B6E5627D34C6E5425D54B654B1CD54C6A552AD74B4E310FD94B554525DA4B4C3814DC4C48310EDC4C48310E
DF4C4D3C1AE04B4C3919E14C47300EE34B422A0BE44B48310DE54B4C3712E64C4B3510E84C493310E94B4B3614EB4C41270AED4B4E3914EE4C4E3A18
EF4C48300EF14B42280AF24B503C18F44C55421EF54B564421F64C564420F84B564522FA4C574827FB4B564521FC4C564522FE4C564421FF4C564521
004D8F551A024D935A1C034D9D6621044DA06A22064D8F561A074D97601E094DA46F240A4DA976270B4DB68D420D4DBE93410E4DC3A2580F4DBD8B31
114DC1923B124DC08F3A144DBF8A2F164DC38F34174DCEB16A184DBF882C194DC89C461B4DC393401C4DA05E171E4DC894361F4DCA9B43214DCA983D
224DAF7121234DB67B28254DAC6B1B274DD2AE60284DD1AA58294DD0A5512A4DD2AC5B2C4DC78D2B2E4DC284252F4DBB7D25304DC88D2C324DD0A54E
344DC98D2B354DCC993C364DB7771F384DD2AA57394DCE9D423A4DBA7A203C4DB7771E3D4DBD7E223F4DC3892D404DCB912E414DAA6718434DC98E2C
454DCF9D42464DC08225484DC98F2E494DBC80274A4DD3AF5F4B4DCD98394C4DD2AA574F4DCFA24C504DCE9D43514DCB9434534DCFA14A544DCA9232
564DCB983D574DC8902F584DC89131594DCDA14D5B4DB87A225C4DC793375E4DBA7C21604DBC7E22614DBD8022624DB6771F644DAF6F1C664DC7973E
674DC59237684DC8963C6A4DC99B456B4DCDAC616C4DCAA04E6D4DC6943A6F4DA66719714DB87C21724DAB6D1B734DB97F24754DBE8528764DC29038
784DBC8428794DC59F507B4DA161177C4DAB6F1C7D4DB0751F7E4DAE731E814DB37A22824DBA862E834DB8852F844DB6822A864DBB8A33874DB8842B
894DBC903E8A4DB989338C4DB480288D4DB27E288F4DBA9345904DBA9448924DBA974D934DB68C3D944DB9964D964DAC7723974DB08130994DB18534
9A4DAF7F2B9C4DAE802E9D4DAE82319E4DB08D46A04DAC8236A14D996319A34D7B3F0CA44D945E17A54DA87F34A74D9F6E21A84DA06F22AA4DA7833C
AB4DA6813BAC4DA1772CAE4D8E5C18AF4D8A5615B14D753D0CB24D814D12B34C895816B54D7A460FB74D88591BB84D7C4D19BA4D946B23BB4D967638
BC4D967A40BE4D8D641FBF4D8D6520C04D8F6D2EC14D8F6E30C34D938254C54D886628C64D866325C74D835D1CC94D84672FCA4D806024CC4D7F632E
CD4D7D622DCE4C7A602DD04D745621D14D735520D34D705523D44D6D5120D64D69552CD74D614B25D84D5C4117DA4D57431DDB4D4E3C19DD4D4D3A17
DE4D4E3E1EE04D4E3C1BE14D42290AE24D442B0BE44D3E2509E64D47300DE74D472F0DE84D4D3917EA4D4B3613EB4D442C0CED4D40270AEE4D4D3713
EF4D4C3510F14D4B330FF24D4E3711F44D523B15F54D543E17F64D564420F84D574827F94D574827FB4D574624FC4D56431FFD4D574724FF4D584929
004E91571B014E894D17034E92591C044E935A1C054F8E541A074E9C6520084E8F561B0A4E9D66200B4FBC8E3A0D4FBF8E370E4FBE8A2F104EC39946
114EBC862E134EC9A75B144EAF7423154FC38E32174ECAA250184FC8973D1A4FCDA5521B4EBF852A1C4EB578221E4EC186251F4EC78F30204FBA7D23
224ECFA550234ECFA651254ECEA047264ED2AB5A284ECFA149294FD1A44D2A4ED4B0622C4EC386272E4EC285252F4EC99234304FBE8229324ECE9B3E
334EC58929354EB6751E364EBB7B20374FD2A64E394FC98E2B3A4EBC7C213C4EC485243E4FB5731D3F4ED5AF5F404ED2AA58424EC38628434FCD9636
444EC68827464EC3872B474ECD9739494ECE9D444A4ED0A0464B4FCD993B4D4FCC94324E4ED5B569504ECC9534524ED1A651534FC08224544FC58827
564FC08223574ECA983E594FA764185A4EB5751E5C4FB2711C5C4EC792375E4EC38726604EAE6E1B614FC69237624EAE6F1F644EC9973B654FCB9C44
674ECCA451684EC99940694ECDA85A6B4ECCA6566C4FC8983E6E4FCBA2506F4EB47720704EAD6E1C724EB2751E734FB0721E744EBE892F764EA8691A
774EB87F26794EBE86297A4FA96C1E7C4EB87E227D4EA86C1C7F4FAE7421804EB78026814EB98329834EB98227844FBE8D35864FBD8C35874FB88228
894EB883298A4FAF76218C4FB98B398D4EB17A238E4EB78832904EBA9244914FC0A665934FB99042944EBA974E954FB78E3F974FAE7A23984FA97526
994FB2832F9B4FB796509D4FAF7F2B9E4EB69C5C9F4FB18A3FA14EA26E1DA34F945D18A34E976019A64EA98033A74EA27225A84EA6792AA94EA47629
AB4FA06F20AC4E92601BAE4E96651CB04E844F12B14F8F5C18B24E753D0CB44E7B450FB54E8B5B18B74E9C7836B74F9C7631BA4E9B7E42BB4E916720
BC4E95712EBD4F916924BF4E8E651FC04E8E651FC14F927235C34E95885CC54E8B6C30C64E8A6E34C84E876B32C94E835F21CB4F7E5A1FCC4E816630
CD4E7E612BCF4E7C6432D04E6D4917D14E74551FD34F735723D54E694B19D64E6B562CD74E69562ED84E51310CDA4E5B441BDB4F5A441CDD4F4E3D1B
DE4F4E3C1AE04E4C3815E14E4B3612E24F3D2308E44F432A0BE54E3B2007E74E452C0CE84E4B3613E94E483211EB4E4E3B17EC4F4B3511EE4F4D3916
EF4E4F3D1BF14E4A320EF24E4C3511F34E51401EF54E564623F64F574623F84E564421F94E564521FB4E574826FC4E584A29FD4F584929FF4E584A2A
005099601E015091571B035091571B04508C5118064F92591B07508B50180950965D1D0A4FB487390C50C095420D50C08F360E50BF8B2F1050C3933A
1150BE89301250C38F341450C9A4581550C48F321750CCA452184FC8973D1A50C995381B50C58B2C1D4FC38A2C1E50C186291F50BF8225214FCFA754
2250CD9D432450D2AA572550D3AC5A2750D1A54E2850CD96352950D3AC592B4FCD993A2C50CE97372E50CE9A3E2F50BD7F263150D5AF5D3250D5AD59
3350D3A9553450B9781F3650CC92303850C68A2B3950CB8F293A50CF99393C50B3701C3E50B9781F3F50BB7A204050D4AB554150BD7C204350D1A146
4450D09B3C4550D09C3D4750CE95324850CE95334A50C88D2C4B50CE98374D50CE98384E50D2A64F5050D5B1615250CD9C435350BC7C205450BC7C20
5550B2701C5750B2701C5850CC993D5A50BD7E215B50C791355D50CC9E485E50D0A651604FC186296150CC9C426250CD9F466450CC9C436650CCA24F
6750CA9A436850C894366A50CCA3526B50CA9B436C50CCA14D6E50C691346F50C58F307050C390367250B57924744FAF721F7550B478207650C3933F
7750A362177950B1751F7A50B579217C4FB47A227E50C397437F50C08D348050BC88308250BD8A318350C49F52844FBE8D358650B07620874FB88228
8850B981258A50BA852C8B50BC8F3B8D50BC8F3D8E50B6832C9050B6842E9150B88B389350B88C3B9450B688359550B991439750B28029994FB2832F
9A50B283309C50B183309C50B183309E50A67324A04FA57427A1509A631AA250996219A450AE853AA650AD8840A750A97C2EA850AC8841A950A98137
AB509F6E22AC50A7813AAE50A7833EAF50A3782BB1509B712DB2509C7229B44F78420EB5509C7228B6509E7934B7509F803FB9509B7835BB4F825114
BC50805013BD50815216BF50936E2BC050937131C24F917235C350927840C4508E6D2EC6508C6C2FC850856225C950866324CA50846326CC4F81632B
CD50805F24CF50816C3DD0507F6C40D250785E2CD350765D2DD450735723D64F674918D7506D582DD94F624D25DA50533510DB505E481FDD504F3913
DE4F4E3C1AE0504D3915E1504B350FE24F3D2308E450462E0CE5503E2408E75042290AE84F422A0CEA504D3712EB4F4D3712EC504F3F1EEE504D3814
EF504A330FF15051411FF2504C350FF450503B16F54F554524F750584A29F850574827F950574928FA50584A2AFC50564623FE5055411BFF5056431E
0051A0692202519F67210351975F1E045191561B055192581B07518C501808518E53190A51BC8D380B52C1943F0D51C398450E51C08D321051C69A44
1151C9A5581251BF872D1452C38A2B1551C48F351752CB9A401851CFAA5B1951C893341B51C286261D51C2892F1E51BA7B221F51C1862A2151D0A550
2251D2A9542451CE9C3F2551CC94332651D2A7512851D5AE5C2951D5B05E2B51C283242C51CF9B3B2D51CE993C2F51D19E403051D09B3B3252C78B2D
3351D3A54C3551A863173751D19D3E3751D19D3E3951CA8D283B51BB791F3C519C53113E51C484233F51D4AB594051C990314251B8761E4352CF9737
4451CF99394551CD912D4751CE97364951CE97354A51CF99384B51D2A3484D51D2A3494E51D4AB565052D2A2475151D2A44B5351C283245451B7761E
5552C386285751C88C2A5851B7761E5A51BD7D215B51BC7D225D51D6B86F5E51D2AB595F51D2AA586152C2872A6351BE81266351BE81266551CB993E
6751CDA6566851C6943E6951C38A2C6B51C48E336C52AC6B1A6E51CCA14D6F51C894387052C28C327251C99B437351C99E497551BB7F247651AA6B1A
7751B87C227951BB81257B51B479227C51C18C2E7D51C8A4577E52BF86278051BF8B318251C1943E8351BC85298451BD8B328652C298468851C29D50
8951BE8F398A51C097478C51BC8C358D51BA882F8E51B8832B9052B8842B9251B37D249351B889349452AD76229652B88B399751B380289851B17D26
9951B791459C51B284329D51B1822E9E51B697519F51B0863AA152AB7E31A351AC7D2BA451B08C44A551B3995AA752A77728A851AD8840AA51B19B61
AB51AD8E4CAC51AA8640AE51A57B2FAF51A57F36B151A78847B252A78847B3519F7226B551A17D39B6519D7328B8519D7731B9529D7A36BB51956A21
BC5190631DBD518A5C18BE51926B27C152926A24C251937335C35193773EC55189601DC6518A6321C852825919C9517F5518CA51866931CC51836124
CD5183662DCF51826C3CD0517F6939D1517A5F2BD351775C28D451714F16D551644010D8516A4F1FD951654919DA5162471ADC515D4C28DD51513710
DE514D3916E0514E3E1FE15148300EE3514B3613E4514C3816E55148310DE751472F0DE95148310EE95148310EEB514B340FEC514E3C1AEE524E3915
EF524D3815F15151401FF35149300EF451513F1DF55153411EF751584A2AF85256431EF951574928FB5155411CFC5156421DFD52584A2AFF51574726
00539C631F0153A0692203529F672105539D65200652945B1C07539F68210953BE93400A52BD8B320B52C1943F0D53C18B2C0E53C79D4D1053C89D4A
1153C28B301253C58E2E1453C6933B1653CDA3501752CB9A401853CB97391A53C78D2D1B53CE9E431D53CFA0461E52CC96361F52CE9D432153C98F2D
2253BF7F232353C689272553D2A54E2652CF9A3A2853D8B5672953D7B1602B53CE94312C53D4A54C2E53D19C3B2F52D09A393152D8B76A3252C78B2D
3353C98B263553BD7C223653BD7D243853D6AC573952CE94303B52C98B273C52AF6B1A3D53B26E1B3F52CB92344052BC7C244152B06B1A4352CF9737
4453D19A384653D29F414752D3A54B4953CE94304A52C385284C52DABB6F4D53D5A8504E53D098365053C78A2A5153C484235353B8761E5453CA9439
5553D1A1495753C183275853B476275A52CC9E495B52D1A44C5C52D0A34A5E53C083265F53B3721F6152C2872A6353BE80236452B2711C6552AA6718
6753BE80246852A562166A53B97A206B53BA7C216C52AC6B1A6E52C186286F53BE82257153B2731D7252C99F4E7353C084267452AF711E7753C58E2F
7853C7973F7953CBA5557A53C5943A7C53BC842A7D52BF8C337E53C290368053B478208152BA82268352C18F368452C297448553C7A55A8752C0933F
8953C096458A52C096468C53C19A4C8D53BC8E398E52B987309052B8842B9253B988309353B27C249453A66D1E9552B788359753B584309852B37F27
9A52B893489B53B68D419D53B1802D9E53A36C1CA053AA7521A153A67222A353B28B3FA453AF8434A553AD8132A652B08C44A853AD883FA953AE8840
AB53AB8339AD53A47323AE52A77F35B053A98947B153A88744B252A78847B352A68949B552A2803CB6539E7329B8529D752DBA5394661EBA529B752F
BC529B7939BE537C4911BF5375430FC0537F4F14C1538F6420C352957A40C553906E2EC653937A43C7538D6929C952835B1ACA5389692DCC52825C1C
CD53846225CF5280642FD0527C5A1FD1537E612AD353795921D45275551DD6536E4C17D752715B2DD8536A4916DA52654816DB52655027DD52543910
DE52533C13E0524B3511E1534D3A16E2534B3614E4533C2208E5524B340FE753442B0CE85341280AE9533E2509EB5248300DEC53381D06EE524E3915
EF534A330EF153483010F253504021F3534D3713F55252401EF653523F1AF853564421F95255421CFA53584A2AFC52574725FD52584A2AFF53574826
0054A26A2201549E662103549C631F0554A169220654A068210754A069220854B98A380A54C1913A0B54C2923A0C54C392390E54C799421054C69031
1254BF84271354C893351454CFA7551654CEA24C1754CB97381854D1AB591A54CFA0471B54CE9B3E1D54D3AA571E54D6B2631F54D9BE772154CB912F
2354CD95332454CF98362554CF993A2754D2A2452854D9B86B2954D3A2452B54D09B3C2C54CE922C2D54D29C3B2F54D5A8503054D3A1433254C98A26
3354C587283554AC67183654C181233854D5A8503954CE922D3B54B16C1B3C54BE7C203D54A861163F54D5A4484054CD95364254D39E3E4354C28427
4454C687284654C98B284754D4A4484854D4A3474A54D6AB544C54D4A4494D54D5A9514E54CE94304F54C5882A5154CB8D275354B8761E5454CF9735
5654BB791F5754CF9D445854BC7D265A54D19F425B54CF98385D54C283235E54CD94315F54D2A54E6154B97A246354BD7F266454CA92326654BD8025
6754BC7D216854BE832A6954CB993F6B54CC9B416C54CD9F466E54CC9D446F54C28A2F7054C892327254C38A2D7354C8973E7554CCA85D7654C69640
7754CCA5547954C89B447B54C591347C54C48E307D54C490347F54C08D358154C497438254C28F358354BF882B8554C396418654C18F368854C39A49
8954C299478A54C5A45A8C54C096448D54BE8F398F54B983289054BA89329154C19E559254BC92429554B7842C9654BF9F589754B98D3C9954B78A38
9A54B37F299C54AE7A259C54AE7A259F54A26A1BA054A97421A154AD7C28A254B28A3EA454AA7825A554B18C43A754AA7B29A854AF8940AA54AE8A43
AB54AA7F31AC54A97C2EAE54A77B2CAF54A57729B154AE9A62B254A98B49B354A3792DB554A0762AB754A3813EB85492611AB9548E5D18BB54875617
BC5491621ABE547B4810BF5474400EC0547B4911C154895B18C354936F2EC554927234C654917133C754906F32C9548A6525CA548B6C31CC5487662A
CD54846022CE547E581BD0547C571BD2547E612AD2547E612AD4547A5C25D654745622D754704F19D9546B4B17DA54674815DB54685124DD54583A0F
DE5453360EE054462D0CE1544D3D1EE2544E3D1BE4543F260AE5543A2007E7544C3612E954402709E954402709EB54371C05EC54402609EE544D3814
EF544A3310F1544C340FF2544A3311F45442280AF5544F3D1DF754554625F854574725FA54574623FB54564522FC54574725FE54584A2AFF54584A2A
0055975D1D025694591C0355A26A2205569D64200656A169220755A26A220956C7A3560A56C4943D0B55C3923B0D55C593380F56CDA8590F55C99A42
1156CA9C471355D0AC5D1456CE9F461556C9902F1755CFA24B1856C286281A56CE993A1B56D2A7501C56D3A64F1E55D7B6681F56CD922D2155D7B465
2255D3A64E2455D3A2462555CF98362655D098362855C88A282955D7AF5B2B56D29A392D55D7AD562D55D7AD562F55D4A1433055CE922D3256CE9029
3355C98B293556AE68183656D3A44D3855D298343955CD8F293A56C484253C55C584233D56D39A353F56D6A5474055C98A284256C281224355D5A346
4556D49F3F4655D29B3B4755D299354956CF95334A56D5A4484C55D7AE584D56D5A5494E56D29D3E5056BA781E5156B6721C5355C789285456C68827
5555C5892B5756D9B8695856D3A44C5956D29F415B56D3A54C5C56D3A64C5E55D0A1475F55CE97366156CE97376355D0A2486455C9943A6556CC9433
6656D1A34A6855CFA0476955D0A5506B55CC9C426C55CE9F476E56C58E326F56C9902F7055CA983D7256CDA24F7355CEA6547556C898437656CB9D46
7756CEAA5B7955C38A2A7B55BE82237C56BF85297E55BE84277F55C3923A8056AB6D1F8256B77C238356BC81248555BF8B308656BB81238856BD872C
8956C398448A56C6A2558C56C5A3598D55C198478F55BE8F399055BD903D9256C2A0569355BF984B9455B9862D9555B889349755B887309856A66C1C
9A56AB731F9B55A0661A9D559559159F559F661AA056A67123A156B58D40A356B58E43A456AC7B2AA656A97623A756AD7E2CA855AE8538A956AF873C
AB55AA7E31AD55AA8238AE55B19B60AF55AB8842B155A88138B255AB9051B455A2782FB556A17222B656A37F3AB856A17931B95593621ABA55845013
BC5693631BBD56976B21BF56804E13C0567A4710C2567C4B12C4568D621EC555926E2DC655906C2AC755917134C9558A6422CB568A6524CC568B6E33
CD568F7F52CF5584652BD05583652DD256806128D3557C5D23D4557E6837D65576561FD755765F2FD95671541FDA556E5424DB556D582CDD555D3F12
DE555C4116DF5551350EE1554D3A18E2554E3D1BE455504429E555432B0BE75548310EE8554B3714EA55462E0CEB553E2408EC55381D06EE5641280A
F0564C3713F1564E3A16F3554E3914F455472F0FF5554B3412F75553401CF855564521F956584A2AFA56574826FC55584A2AFD56574928FF55574726
00579F66210157985D1D03578E5119055794591C0657975D1D0757BB8B370857C7A55A0A57C391360B57C18C310D57C7953A0F57D4BC781057D0AD60
1157D0A9581357CD9D431457CC98391557CF9F461757CB93321957D2A44B1957D2A44B1B57D4A9521C56D3A64F1E57D5AA542057D2A0422157D29E3F
2257D19B392457D097342557D09B3E2757D095312857D29A382957CB8E2B2B57D8AC542D57D49D3B2E57C6872A2F57DDBB6D3057CE912C3257D5A447
3357DAB15B3557B36E1B3657D6AA533857D6A3443957CB8D2B3A57A259123C57D6A64A3D57D49D3A3F57BF7D224057A75F154257C98A294357BF7D21
4457D196314657D39C394757D399344957D0942E4A57D39C394B57D6A5484D57D0942F4E57CF922C4F57B16C1A5257C384265257C384265457D2A24A
5657D8B15E5757D9B3615857DAB86A5A57D5A74E5B57D3A1455D57D29E405E57CF97346057CE95316057CE95316357C990316457D3A64E6557CE9939
6757CF9B3C6857C58A2B6957C486246B57D2AB586C57D5B56A6E57CFA34B6F57CFA34C7157CFA5507257D1AF637357CFA5517557D1B0647657C99639
7857C89B477957B5761E7B57A25F167C57B5771F7D57C1892D7F57C18B308057CDAC628257CDAE658357C79A458557C79D4A8657B0731F8757B77D23
8957C191398A57C499468B57C49D4D8D57C399488E57C5A3589057C197479157C3A0549257BF95449457C09B4F9657AC731F97579C5F1798579E6218
9A579D61189B57A66C1C9C57A0661A9E579254139F57B17F2BA157B9964EA257B58C3DA357B38939A556B2893BA757B28C41A857B38F46AA57B18D45
AB57A47122AD57AF8E48AE57AC8338B057AE914FB157A98034B257A9843CB457A78138B557A57F38B75793621DB85796671FBA57895615BB57895716
BC5793631CBD57996B1DBF577D4911C0578A5A17C257804F13C357693309C557936D29C657947232C757926F2DC9578F6D2DCB577C5015CC57825818
CD578C723BCE578B713AD057825D1ED15784672ED3577C591ED5577C5D25D65777541AD757735119D957755C2CDA5770531FDB57705728DD57694F21
DE57665127E05650340EE1574C300CE2574B340FE4574D3A17E6574E3B19E7574D3A18E8574B3510EA574A330EEB574A330FEC57442C0CEE57472F0D
EF57442B0CF0574E3813F2574C3611F357442C0CF557472E0DF757513B15F857533F1AF957574726FB57574726FC57574827FD57574624FF5755401A
0058A66E240158AA73260359A56C2304589A601E065890541A0759C2943E0958CEB4700A58C89E4A0B58C48E310D58C7943B0E58CC9F480F59CFA450
1159CEA0481259CF9F451458CA91311658D09F431758B97A241859C0842B1958D2A44B1B59D3A2471C59D3A2451E58DCC1781F58DCC0762158D29E3E
2359D7A9502458D29B392558D198352658D0932C2858BF7D222958C283272B58D5A1422C58D39A372D59D9AC522F58D39C393158C98A273258D9AA50
3458BF7C203559C684233658D49E3F3758DEBB6B3958B06A193B59DAAC513C58D59D393D58D39A393F59AB63164058B36D1A4159CB8D2C4358C98B2D
4459D298354659C17F214759CF902A4958D8A94E4A58D7A6494B59CF95334D58C889284E58BB781F5058C989275158CB8C275358CE993E5458D4AA58
5558D7AA515759DAB5625858D7AB535A58D8B25F5B58D3A0425D58D19A385E58D2A0445F58D2A0426058D4A64D6258D8B5666458C486286559D3A750
6758CC922F6859BF7F226A58D0A14A6B58D1A34A6C59D3AB576E58CD993B6F58CC9A417059D2A9557258D0A7537358CA94357559D0A7537658C48C2F
7858B87A207959CDA04A7A59CB9C447C58C9A2547E58C99C457E58C99C458059C79A468158C490338359C38C2C8558CAA6588659AA6B1C8859BA8127
8959BA80248A58BE892E8C58BD882C8D58C8A9618F59B278218F58BC8F409158C4A1569359C3A1579558B279219658B67F2697588D4D109859945413
9A589254129B589D61179D59B68D429F58B07B24A059B99347A159BC9E5AA258B58A3AA459AF7D27A558B48A3CA758B1883AA859B38C41AA58AF8436
AB59AE8233AC59AB7B2AAE59B08D48AF58A67525B159A97E32B258AB8740B458A5792CB559844C12B758875113B858804910B95996641ABA589B6C1F
BC589F7C39BE599F7B36BF58875515C059885717C2588A5A18C3587E4C12C558936E2CC658926A25C758947436C958927438CA58937940CC59815617
CD5889682CCE588C723BD058845E1DD258856C37D35882642CD45981632AD6597F6633D75876541BD85875541CDA58735A2ADB586E501DDD586B5223
DE58654819E05854350DE158492A0AE2584D340EE4594F3F1FE5584B3613E758504428E8594D3A17E9584A330FEB594B3612ED584A3513EE58432A0B
EF58432A0BF159504121F258493210F4594D3814F558462D0CF759503C17F859544626F958574725FB59574827FC58554019FE58574725FF58584B2D
005AB7832C015AB6812B0359A56C23055AA06621065ABE8D37075AC29038095AD0B6720A59CDAB5F0B5ACBA14C0C5ACFA9590E5AD0A856105AC9902E
1159CEA048135ACB9435145AD2A44C1659CA92331759CD983A1859C0842B1A5ACF942F1B5AD8B25F1D5AD5A74C1E5AD39D3C1F5AD5A548205AD29934
225ADBB7662359D7A9502559D4A040275AD09430285ACC8F2D295AD6A54B2B5AD9AB502C5AD49C382D59D9AC522F5AC07D20305ACF912C3259D59E3B
345AD59E3D355AB8731C3659C88A2C375AC07D233959C483243A5ADCB35D3C5AD3A0443D59B9741D3F5ABB761E405AD39832425AD69F3C435AD39936
4459D29835465ABC7920475AD7A548485AC584234A5AD8A7494C59D49F404D5AD3A0464E5AC687294F5ABF7D22515ACF9637525AD8AA505459D7A74C
555AC48223575ACF9533585ACD91305A5AD4A0405B5AD9B05B5D5AD39F405E5AD7AC545F5AD19A37615AD5A64B6259D29F42645AD19D3D655AD7B15F
665AD3A44A685ACA8F2C6A5AC386286B5ACC922D6D5AD3AA566D5AD3AA566F59CE9D42715AD0A24A725AD1A7537359C88F2E755AB2711C765AB16F1C
7859CDA350795ACB993D7B5AC68D2E7C59C9973B7D5ACA9A427F59C7953B815AC69031815AC690318359C38C2C845AC38B2B8659AA6B1C875ABB8126
895AC69D4E8A5AB57C268C5AC18D318D59C08D338E5AAF731E905AB378209159BD8E3B935AA76A1B945A9858149559A66A1B9759A06418985AAE7520
995AA165199B599355159D5ABD984C9F59BA9244A059B99347A159BC9E5AA25AB68A39A45AB07D28A55AB17E26A759B48E43A85AAD7D2BAA5AAE8233
AB5AA7721FAC5AAB7924AE5AB1904BAF5AAB7D2CB05AAD863CB259AB8841B459A67D33B55A8E5715B65A946019B85A895314B95A854F12BB5AA37C34
BC5AA3813DBD5AA48545BF5A9C732CC15A9B793CC25A845214C35A804E13C55A95702DC659946E29C859916822C959927133CA59906D2CCB5A8E6825
CD5A855C1CCF5A794D14D059825C1DD15A896E37D35A887341D45981632AD65A836E3FD75A7C5D25D8597B612EDA5A785F2EDB596F501DDD5A664413
DE596B5428DF59664C1CE15A5D4318E25A5C461EE45A52482DE55A4D3A19E65A4E3C19E85A4E3E1DEA5A422A0BEB594B3612EC5A4D3915EE5A432A0B
EF5A391E06F05A472F0DF25A4E3B17F45A503F1EF55A4D3712F65A42280AF75A4F3A16F959523B14FB59574827FC5A574828FE59584A2BFF5A584C2D
005BC09440015BBF913B035BBB872E045BB37E2A065BC08D33075BC3943F085BC99F4B0A5BCCA3520C5BCEA5510D5BCEA34D0E5BCFA34D0F5BCE9F46
115CD3A852125BD2A751145BD3A64D165CD3A347175BD09A38185BD6AB54195BD5A74E1B5BD4A3451C5BD9B3601E5BDCBA6A205BD0932D215BD6A547
225BDCB664235BD6A243255BD6A03E275BDAAE55285BD29732295BD69F3B2B5CD9A5462C5BDFBC6C2D5BD6A64C2F5BC07D21315BD29632325BD3962E
335BD69C37355BCF8E27375BC38021385BE2C57A395BDFBC6A3B5BD6A54A3C5BC787283D5BCE8E293F5BD79F3B405BCE902C415BC5852A435BD6A141
445BDFBA67465BC7872A485BC98826495BC786264A5BD9AA4D4B5BD8A6474D5BD199394E5BC28125505BB46F1D515BD49D3B535BD39B39545CD49C3A
555BC68525575BD9AF59585BDBB6645A5BD5A3465B5BCF97375D5BD6A64A5E5BD4A040605BD3A040605CDCBC6F625BD19936635BD19936655BCC902C
675BD19E3F685BD2A144695BD3A3486B5BCC902C6D5BD3A9536E5BD4AD5B6F5BD1A147715BD2A751725BCF9D40745BBD7F24745BBD7F24765BA86417
775BB07121795BC892367A5BBD7F227C5BC58F337E5CCFA7557F5BCB9E47815BC79336825BCDA757835BC99F4C855BC69740855BC69740875BC28E33
895BC89F4C8A5BCAA85C8C5BC599448D5BC190378E5BC59C4B905BAB6E1C925BAA6E1D935BA46619945B9E5F18965BA26519975BB67F27985BBB872D
9A5BB27C259B5BBE97499C5CBE95479E5BB98A369F5BBB9244A15BB88D3BA25BBA9448A45BB68938A55BB2802BA75BB48A3BA85BB7954EA95BB48E43
AB5BAD7A25AC5BAE7E2BAE5BAF883CAF5BAF883CB05BB08C45B25B9F6C1EB45B80460EB55B925C17B65CA37324B85B9C6B1EB95BA27628BA5CA88845
BC5CA4823EBD5BA58A4DBF5B9E762DC05B8F5F1BC25B804C12C35B804D12C55B976F29C65C956B23C75C9B834CC95B906926CA5B8B621FCC5B8A601D
CD5B8A601CCE5B89611ED05B8B6E36D15B89692ED35B866B35D45B82622AD65B826731D75B7F6530D85B7C5D25DA5B76551EDC5B694613DC5B694613
DE5C674614DF5B6B5324E15B53320CE25B5E4519E45C584118E65B4C3713E75B4D3A16E85B4E3B18EA5B462E0CEB5B4E3B18ED5B4A330FEE5C49310E
EF5B391E06F15B4D3916F25C4F3F1DF45B503F1DF55B493210F75B4B3410F85B4F3813F95C53401DFB5B584929FC5B594E30FE5B594F33FF5B594F33
005DB8832D025DB5802C035DBD8D38045CBF923C065DC79C48075DC6963D095CC58F320A5CCB9E490B5CCD9F480D5DCD9A3D0E5CCC983A0F5DD1A34A
115DD7B465125DDABD73145DD09C3D155CD19F42175DD9B462185DD9B3611A5DD5A1421B5CD39E3D1C5CD7AB521E5DD8AA4F1F5DD59F3E215CD8AA4F
225CD59D39245DC6872A255DD9A84A275DD49A36285CD59931295DDAAA4E2B5CD9A5462C5DD9A6472E5DC786272F5DCE8E29305DD8A23F315CD69C36
345CD49934355DBF7B20375CC68425375DDBAB4D395DD4972F3B5DD0912B3C5DD69E3C3D5DD295313E5CC0802A405DCF912F425DBF7A1F435DC68423
455DD3952E465CDAA84A475DD59932495DD6A03F4A5DD7A03C4B5DD8A3414D5DD3952C4E5DBF7C214F5CD6A242525DDBB058535DCF922E545DD6A142
555CCC8D29575DD19733585DDDB867595DCD902D5B5DD9AC535C5DCA8D2D5E5DD8AC53605CDCBC6F615DD5A446625DD39C3A645DD19936655DD5A347
675DD3A143685DD6A951695CD4A64D6B5DD3A4486C5CBB7E286D5DD6AF5C6F5CCC912E705CD1A146725CD1A34B745DC98F2E755DD0A24A765DCC983B
785CC48828795DC68A277B5CBE80227C5CC388277D5CCA983B7E5DCD9E46805DCA993E815DC78F2F835CC08629845DB77920865CB1721D875DA76618
885D9955128A5DBD852B8C5DBC84298D5DC2923B8E5CC69F50905D8C480D915C8D4A0E935C9D5D16945CAF741F955D935211975DBC8C39985DC19949
9A5DC19C4F9B5CB57F289D5DBE96479F5DC1A5609F5CB88730A15CB98D3BA25CB98F3FA45CB78D3DA55CAE7923A75DB48530A85DA8711EAA5CB08331
AB5CB08331AC5DB38D42AE5DAF8231AF5DB28F48B15DAA7925B25CA06C1FB35D99641AB55D9B671BB65D966018B85D915C17B95CA88642BB5DA3792F
BC5D905D18BD5D8A5515BF5D844F12C05D834F13C15C7A450FC35D824F13C45C956A25C65D956A22C85C936A23C95D946C27CA5D825316CC5D927031
CD5D8D6522CE5D8A601BD05D835A1AD15D87611FD35D8D7B4BD55D7E5A1ED65C836934D75D7F5E22D95C7B5C24DA5D745119DC5C6D4914DD5D6A4714
DE5D674412E05C674B1BE15C54320CE25C5F4214E45C584118E55D56421CE75D4D3813E85D4E3C19EA5D4D3815EB5D48310EEC5C4B340EEE5C49310E
F05D42280AF15D462E0DF25D50401FF45C4E3913F55D504020F75D4F3B18F75D4F3B18F95D513D18FB5D584929FC5C594E30FE5C584929FF5C584A2B
005EBE8B30025EBE8C35035EBD892F045EBA862D065EC49034075EC99A42085EC1882A0A5ED2AF610B5ECEA34E0D5ED1A7510E5ECC983B105ED1A249
115ED4A953135ED5A850145EC88C2B155ECC8F2D175ED5A548195ED49D3A1A5ED9AE571B5EDAAF591D5ED7A6491E5ED59D391F5ED8A84C205EDCB35C
225ED8A648245ED8A546255EDBAC50265ED9A646285EDBAE55295EDDB25A2B5ED9A3402C5EDAA7472D5EE0BC692F5ED5972E305ECD8C27325EC17D22
345ECA8928355EAF6617365EC58428385ED7A344395EB26A193A5ECC8D2B3C5EDCAA4B3D5ED9A23E3F5EDAA543405ED59B38415EBD781E435EC48121
455EAE6617465EB66F1B475EC28026495ED9A23E4A5ED2942E4B5ED9A5454D5ECE91304E5EB97727505EC07C20515ED1922C535EDAAE56545ED69E3A
565EB56F1C575ED39936595ECC8D2B5A5ED297345B5ED8A7495C5EDCB5605E5EDCB664605ED6A243615EDAB25E635ED39C39645ED39C3A655ED7A94F
675ED29936685EC88A286A5ED6AC556B5ED3A3466C5ED9B6676E5ED29F416F5ED5AC56705EC58A2F725EC98F2F735EB17020755ECE993A775ECB912F
785EC68A29795EC88C297B5EC184267C5EC98F2B7D5ED0A8547F5ECA9436815EC89233815EC89233835EB2721D845EA86719865EB87A20875EB2731E
895ECAA2518A5ECCAA5D8C5EB97D228D5EBC852A8E5EA46418905E9E5C15915E8D480D935EB1751F945EB1751F965EBF8E35975EC29947985EC4A45B
995EC095439B5EC4A55D9D5EBD903D9E5EC19E55A05EBF9C52A15EBE994EA25EC1A868A45EB58229A55EB78A37A75EB4832CA85EAE7A27AA5EB7944B
AB5EB38737AD5EB28738AE5EB38D43AF5EB1883CB05EAB7A27B25EAF883DB45E9A641AB55E945E19B65E7B3F0CB85E8B5414B95E905A16BB5E9E7129
BC5E9C712BBE5E814A10BF5E7F4910C05E966A28C25E855113C35E99722FC45E9F8040C65E93671FC85E97702AC95E977330CB5E8A601FCC5E95773B
CD5E885C19CF5E8E6826D05E8A6220D15E815617D35E88682DD45E8B733FD65E83642DD75E867140D85E7E5C1FDA5E7A5921DB5E78571DDD5E684412
DE5E644010E05E6E572AE15E6A5429E35E66542CE45E604A21E65E544525E65E544525E85E4D3B19E95E4E3F1FEB5E4D3A17ED5E4A330FEE5E4D3813
F05E3D2308F15E3D2308F25E4E3C1BF45E4E3A16F55E503E1BF75E472F0EF85E503D1BFA5E533F1AFB5E564523FD5E574928FE5E574726FF5E574725
005FB9832C0160B98532035FBE8B300460C0913C065FC99C46075FC48D300960CEA24B0A5FCC9A3E0C60C78E2F0D60C4892D0E60D4AB560F5FCE9837
115FD8B464135FDAB96A145FD39F42155FCF94301760D39A37185FD7A84D1A5FD7A6481B60D69F3C1D5FD8A6481E60DDB5601F60DEB7622160D8A13E
2260DFBA66245FDCB157255FD69A332660D9A23F2860DDB055295FDEB35B2B5FDAA94C2C5FDEB45B2E60D5962E2F5FD08E27305FCA8825325FD1932F
3460C07C22355FBA741D365FDAA748375FDEB35A3960C37F233A5FDCAB4C3C5FDAA3403D60DCA8463E5FE1B9644060B974204260CC8A25435FB06818
44609B4E0E465FCD8C29475FCD8C26495FDDAD514A5FDAA6464C60D3942C4D5FD4952C4F60DCAB4E505FBE7C24515FCD8C265360B66F1B5460C88523
565FBE791F5760D3952C595FDAAB505A5FCF96375B5FDEB9665C5FDAAE555E5FD9AC525F5FDCB764615FDAAF576260DAAE566460D9AB52655FDCBB6C
675FCA8B28685FD09632695FCF942F6B5FD9B3606C60D29B386E60DEC6816F5FD5A8517060D3A246725FD19F43735FD2A44A755FD3A74F7660C68B2D
775FD09E41795FB878217B609F59137C60B7771F7E5FA764177F5FB5741E805FBB7C218160BE8022835FA36016855FBD8123865FB4751E8860AD6D1B
8960C28D338B60A15F168B60A15F168D5FA463188E60AC6D1B9060C08B31915FA565189260C08B2F945FC08F37965FC6A1549760C08D33985FC19847
9A60C197459B60BF8F399D60BD8C359E5FBC8D379F60BD913DA160B9862EA360BA8B37A460B5822AA55FB78834A65FB27D24A85FB4822CAA60B27F29
AB5FB79247AC5FB38B3DAD60B58D40B060B5934CB160B28D44B260925A19B360905715B55F955E18B65F83480FB860864C11B95F854D11BB60733709
BC608D5715BD5F7C430EBF608E5A16C05F824D12C25F986C25C360A68F56C45F9D762FC65F986B1FC85F94671DC960936720CB5F916824CC5F947333
CD5F95773CCF5F906D2CD05F8D6A29D25F835A1AD35F8B6C30D45F8C733ED65F876B33D760866D3AD95F6D4511DA60714A13DB60765017DC5F785B27
DE606D4813E05F6F5424E260684A18E25F5C3B10E45F645028E55F5E4920E7604F3711E85F4E3C1AEA5F4F4122EB5F4E3E1DED5F48300EEE60472F0D
EF5F4C3712F05F432A0BF260442B0BF4604E3A17F55F4F3D1DF75F4D3510F85F4A3310F95F4E3812FA60523C16FD5F574623FD5F574623FF60594D2E
0061BF8D360161C69E4D0361C59C4B0460C0913C0661CCA14D0761CC9F490861C9963E0A60D1A8530C61C689290C60C78E2F0E60D4AB561061D7B05C
1161D4A3461361D4A1411461D6A84F1561D5A64D1661D094311861DCB5611A61D9A84B1B61D9A94D1D60D9A7481E61DDB35C2061DBA94B2161DEB55F
2261E4C87D2361E4C87D2561D8A03C2761DCAA4A2861DBA8472961DEB2582B61DCA94A2C61DDAD502E61D597302F61BF7A213061C37E203261BF7A21
3361D0902B3560D498333661E1B8603761D89B333961D5972F3B61E1B65D3C60DFB1573E61E0B4593F61CA88284061D89C364261D1902A4361BE781E
4561DBA84A4661D1932F4861DDAB4D4961D699334A61C27E224C61D1902A4D61DCAA4B4E60DDAE534F61DFB55C5161A55A125361AD65185461B46C19
5561C07B1F5761D3962F5961DCAF545A61D196355B61D8A6475C61D499345E61D69C375F61D7A03D6161D69F3C6261D49A346461D399346560DAB25D
6760D19A3A6861D5A0406A61DBB7666B61D5A4476C61D5A54A6E61DAB6667061D5A64B7061D5A64B7261D3A2457360CF97357560BA791F7661C98C28
7861B26F1C7961964E0E7A61A45E157C61B2701C7D61B5741D7F61AC69198061BD7E228261B6761E8360B5751E8561C791368661C38A2D8861C79032
8861C790328A61AF701C8C61B87A208D61C48E2F8E61C288269061BD85299261CBAA5F9361C28F349561C8A3569561C8A3569761C9AA639861C49A48
9961C49D4E9B61C197469D61BE8F389E61BC8F3DA061B67F25A161B9842BA361B57E24A461B78127A561AE7824A760B68733A861B78B3AA961B5832D
AB61B68B3AAD61B68F43AE61B89A56B061B5934CB160B28D44B261935915B4618F5615B561A36F1EB6609E691CB8618C5414B961753909BA61783C0B
BC617D440EBD619A681DBF608E5A16C061A5823DC260A68D52C3619E7733C56199712EC661986E27C76095671CC9619A7634CA6193661DCB6190641D
CD617D4E15CF60947940D061906D2BD1618B6321D3618C692AD5618B6E35D661896D34D761714714D861744B13DA61673D0EDC61734E16DD616E4913
DE616C4713E0616B4915E161715726E2616B4F1CE461604112E5615F4213E76159451EE8614E3A16E9614D3814EB614C3510ED604A3310EE614A330E
EF6148300DF16149320EF261462D0CF461432A0BF5614E3A16F761503E1DF8614A320EF9614F3915FA61523F1BFC61595033FD61595034FF61584B2D
0063AE75260163B57D2A0362BA86310462C798400662C995390762CDA0480862CD9B3F0A62CD97360B62CD97370D62D3A4490E62D3A3480F63DDC076
1162DBB96B1362D6A5471462D9AE561563D7A84E1763D59C3A1862D6A13F1A62D8A5451B62DAA84A1C63DDB25B1E62DAA6452062DEB2592163DFB35A
2262E0B8622463D99F382562DDAE512663E0B55D2862DEB0542962DCA9482B62DBA7482C62D597302E63B9721C2F62BA721C3162CE8D293262DBA645
3362D89E393463DB9F363763C681213762D2932E3963DEAE523B62DEAB4B3C62E1B45A3D62DCA7463E62DFB0534062DBA3404263D698324362DAA13B
4462D9A2424662DFB0534762DEAE504962D79D394A62CF8D274C62D9A03C4D62DFB2574E63DBAA505062AE65175263C27C205262BC761D5462C58123
5662D3942B5762CE8D275862D396315A62CD8F2F5C62DEB45E5D62DCB0575E62D79E3A5F63DEB45E6162D49B366262D398326362D499336563CA8B2B
6762D5A0416863D7AB556A62D49D3A6B62D9AF586C62D4A03F6D62D39C3A6F62C78A2B7062D09A3B7262D6AA537462CE9A407562CD94327662CB9233
7862BC7B207962A55F157A63B26E1B7C62A25D147D62B7761F7F62B3711C8062B5741E8262A764178362C284248462BF842B8662CEA7578762BE8224
89629D59138A639E5A148C62B3741E8D62C591368F63BD83279063C694399263CBA95C9262CCAC629462C596409662C69D4B9763C28E339963C59F50
9A62C49B4A9C62BE8B329D63BB84299F62BA8326A062B88227A162B47C23A362AD741FA462BB8E3CA562B58027A762B5822AA863BB9548AA63B58531
AB62B78E3FAD62B1812DAE62BA9D5AAF62B58F44B163B6944DB3639E671BB3639E671BB5629E691CB76283480FB863935C17BA6280450EBA6280450E
BC63874F12BE62854D12BF6293601AC062A88847C162A48039C363824E14C562A0803FC662A08140C8629D7C3BC9639E8041CA629A7837CC627D4C12
CD63815014CF628F6622D0628B6423D262907237D3628E6D30D462896424D6628A6D34D7627D561AD8627E5719DA637C5619DB63764F15DD626B4411
DE62684210E06372521BE1636E4E1AE2626F582BE46254320CE56255350DE76252360EE863442609EA624D3814EB624B3511EC624D3A17EE62472F0D
EF634B3511F06348310FF2623D2208F36348300EF563462E0DF6634E3913F863462F0FF962503B15FB62534323FC62574725FD62574826FF63594D2F
0064C69D4C0163B57D2A0264BB86300564C9983F0664CEA0470763D1AA580864CF9E420A63C3882C0C64D3A2450D64D19E3F0E64DCBE731064D9AF5A
1164D199371364DEBB6B1464DCB45F1664D399361763D59C3A1864DAA84A1A64D9A4421B63D5A0411D63D4952C1E63DAA5432063E2C1712163DFB35A
2264D3942D2364DCA6442564E0B55C2663E0B55D2863D79A322964DCA7442B63D79A312C64BE781E2D64C17B1F2F63BB741C3163E5C3723264CB8A29
3363D89C353564C782233664CD89243763C681213964E3BA623A64DCA33C3C63DFAF503D64DFAC4B3E64DFAB494064E6C5754163D597314364D2932F
4464E3BB644664E3BB654864D698314964C884244A63D5962F4B64D799314D64DDAE534F64AB60145064C782225164BF791E5263C27C205463BF7B20
5663CF8E285664DAA3415864E1BB675A64DCAC4F5B63DAA8485C64CC8E2D5E64D0912B5F64DDB0576163D1942F6264D69E3A6464D9A6466563CA8B2B
6664CB89256864DBB0586964D298346B64D7A6486C63D6A5486D64C482226F63C889287164D4A2447264D7AC547463DBBB6E7564D8AF5B7764C78A29
7764C78A297964AC66187A63B26E1B7C63B5731D7D64C588287F63B979218164C387278264B475228364CA973F8463CD9D458664CC9B3F8764B27320
89639F5B148A64B2721D8B64A25F168D64B2731D8F63BD83279064CEAC609264CCA95C9364CAA3529464CDAF689563C9A5579764C69D4A9964C18D32
9A64C2943D9B64C08C329C64BC85289E64B0751F9F64B87F23A164BC882EA363B9852CA464BD9341A564BA8931A664BC9241A864BB9242A964BC964A
AB63B78C3BAC64B88F41AD64B38430B064B58C40B164B1822FB264B18537B3639E671BB564905614B6649A6319B864793C0AB964864B10BB647C410C
BC647F440EBD64854D11BF648E5815C064A57E38C2649D6F24C3649A691CC464976922C664A28342C763A48F57C964966B24CB6496702ECC64956E2A
CD64855616CF648F6727D064926A25D164926F2ED264957C45D5648B6B31D6638B6F38D76465360BD964805A1DDA64764D15DC64775016DD64754F15
DE63724D15DF647B6331E164765C2AE2636F501CE46455300BE5634F2C09E7644A2909E86454370FE964462B0BEB644E3C19EC644D3A18EE644C3713
EF6448310FF164462D0CF26441270AF4643E2408F563462E0DF7644A320EF863462F0FF96451401EFB64513C16FC64564624FE6455421CFF6455401A
0065C5943B0165C493390365C6953B0565CA983D0565CA983D0765D1A6500866D3A64F0A65D6AE5B0B65D19D3D0D65D6A9510E65DBB8681065D9AF59
1165D1932B1265D7A4451465E0C2751666DDB1581766D6A0411865DBAF571A65CE8E291B65D9A13D1D65D69C391E65DDAF531F65E1BB662165DBA84B
2365E2B9612465D8992F2565D89C352665E0B3572866E0AE4E2A65DA9C322B65C581232C65BF781E2E65DCA33E2F65E4BC653066DA9B313265CF8B25
3366D9992E3465CA86233665C17A1F3865D4932C3965E2B65B3B65E1B3563C65DA9C323D65E4BC653F66E4BB634065E8C97B4165E1B55C4365E3BC68
4465E2B85F4665E7C8794765E1B2564965BC76214A65DDA9474B65DFAC4C4D65BE781E4F66BF781E5065B269185265B36A185365D08F2B5466CC8A28
5665D08F2B5765CD8A255865DEB0545965DFB45B5B65E1BB675C65DBA7465E65DCAB4D6065D599326165D4952C6265D9A6466365DAA7476565D59933
6665B56F1B6865DAAB4F6965D8A5456B65D095316D65C07D206E65B56F1B6F65CC8C277165D29A377265CB8D297365D0952F7565DAB5647665DEC37B
7865C586267965A25B137B65C789267C65BF7F237D65CF9A397F65CF9B3E8165BB7B208165BB7B208365CFA34E8465CD993C8665C690368765A56116
8965BD7F228A65AF6E1B8C65B2721D8D65B476218F65C793369065CEAA5C9165C8983F9365C799419466CAA14F9566CCAB609766C698429965C8A457
9A65C3953F9C66C290389D65BF8C339E65B47B22A065B1761FA165AD721EA366B88126A465B67F25A565BD9240A765BE974AA865BD984CAA66BD9A50
AB65B6852EAC65B5842EAE65B78E3FB065B17F2AB165B7944BB265B7954EB365A26D20B5658E5313B6658C5112B7658C5112B965864B10BB65793C0A
BC657F440EBE658B5314BF65925E18C06597651CC2669E742EC3658B5615C565A48341C665A38341C865A07E3BC9659F803FCA65A08346CC6699722E
CD65895A18CF6573400ED06569350AD16590661FD36593773CD4658B6729D66671420FD865815818D866815819DA65774D14DB66887240DD6578541B
DE65724C15DF657E6635E165775B26E3655C370DE465603E10E565522E0AE765432005E86556390FEA66523B14EB654E3B19ED65504122EE654E3B18
EF654A330EF165452D0CF26541280AF365371B05F5654D3915F76543290BF86548300FF965524323FB65513D18FD6555421DFE6555411BFF6555411C
0066CBA75B0267C89D490367C48E330566CD9E460567D0A5500766D1A44C0867D7B4640A67C3872B0B67CA91330D67D29C3B0E66DCBB6C1067D5A03E
1167D49B371366D7A3421467D1932E1567D79F3A1766D6A0411867BE7A201966D5A0451B67DAA03A1C67DEB1561E67DDA9481F67DFAF512167D69832
2266DCA6422466DDA6422567E3BB632767DB9E332867E0B2572966DBA23D2A66D99A2F2C67D7972F2D67E4B9602F67D6962E3067C47D203267D99C36
3367D18E293567DEA9483667D99A313867E1AF4E3967DEA6413B67E0AA483C67E6BF683E67E7C26E3F66E4BB634067D9992D4166E3B85E4367D99D37
4467D08F2C4667E0AD4C4766E6C3704966CA892C4A66DCA23B4C67D598344D67CD8B2B4E67A558115067C17B1F5166C580215367BF781E5467DDAA4A
5566DCA6435767DCAD535866C884235A67DDAA495C67DEAE505D67DDAC4D5E67DDAA4B5F66D3932B6067DAA5426266D9A2406467D6A0406566CD8E2C
6766D79E3A6866DCB1596967CA8B2A6B66D296306C67D195336E67DAAD546F66D49A357166D5A03F7267DBB35F7467D6A5487566D8AD567666D6A94F
7866C483237966C788257B67D098357C66D19C3D7E67CF96337F67CD96388167D09D3F8266D4AD5A8366CE9A3C8466CD97378666C98F2C8767B8781F
8967B3731D8A66C085298B66AD6C1A8D66B1711D8F67C085279067CCA14D9167D1B36B9366CAA2509467C89A429567CCA95B9766C698429867C69740
9967C492389B67BA81259D67BE87299E66B57A219F67C29743A167B87F24A366B88126A466B88329A666BE9443A766BF9A4EA867C3A763A967BE984A
AB66B5822AAD67B78A36AE66B78B3BAF67B4822CB167B58938B267BA9C58B366B07F2BB5678D5212B667955C16B8679A6319B9678F5614BB67A16D1D
BC67955E17BE677B3F0CBF66A17021C067A5782BC267A3782CC36793611BC56795631AC6669F7428C86697691EC9679C7228CA66A18447CC67A18950
CD66855516CE678B5C18D0666E3A0CD167805014D3678F6724D467855917D5677D4F14D767815617D9667A5015DA67886B31DB67886E38DD67805C1E
DF667E6634DF677A571EE1676B4512E3675C350CE467522B08E56757320BE66654310BE867421E04EA674A2D0BEB664E3C1AED664E3D1CEE664C3611
EF674C3713F0663E2408F266442B0BF466442C0CF5674B340FF766432A0BF8664F3C19FA67513E1BFA67513E1BFC66523D18FD66543E17FF66513912
0068CCA7590168CDAE640368C38D330468CC983A0568D0A34B0768CC922E0868D7B15F0A68D29F410B68CA8D2B0C68D5A2430E68DEBD6F1068D9AA4F
1168DEB8641268D9A7481468DDB35A1568DFB6601668D0922E1868C987251968C885241B68DBA33E1C68E1B8601E68E1B75E2068E5C06D2168C58123
2268DBA0372468D4942F2568DFAC4A2668E3B75C2868DB9F382968B66E1C2B68D693282C68E3B75B2E68E7C26E2F68D99B323168D79E403268DFAA48
3368DCA1393568E1AC4A3668E2B1513768E5BA613968E0AB473B68E3B2533C68E7C0693D68E1AC493F68E2B0504068E0A9444168DFA7404368DA9C32
4568E0AC494668E2B1514768E0AC4A4968B166174A68DDA4404C68E2B4574D68D89C384E689E500E5068BD751C5168DA9D345368C0791E5468DB9F36
5668DFB25A5768DAA5475968DCA6455A68E3BB665B68E0B45A5C68DCA7445E68DFB1555F68DFB3596168DDAB4D6268DDAC4E6468B068186568D9A74A
6768E0B9656868E1BE6E6968D497306B68D498316D68D79F3B6D68D79F3B6F68D8A4457168D8A84C7268D8A94D7368DAB15B7568D49D3A7668D8AB52
7768D5A4477968D096337B68C88C2D7C68C484247E68D098367F68D19C3C8068D5AC588268CB902D8368CA8E2B8468C98C288668CE9A3B8868B7761E
8968B6751E8A68B3731D8C68B3721D8D68CD9E468E68D0AC5D9068CCA14B9268CB9E479368CDA7579468CCA6569568CAA14E9768C38C2D9968C5953C
9A68C18A2B9C68BF892E9D68B378219E68C08D359F68BE892CA168BC872DA268C19642A468A26519A568BD8F3BA768C4A763A868C2A45EAA68BE974A
AB68BC9344AD68B78731AE68B98E3DAF68B88E3FB068B58733B268B58A3AB468B48A3CB568B18331B6689D651AB8688E5413B9689D661ABB68915815
BC689B651BBE68743608BF6882480FC168AB8944C268A77E34C4689F7226C4689F7226C6688F5C17C8688C5916C9689C7530CB68A18548CB68A18548
CE68916521CF6876430ED06876440FD1687F4F13D3688B5F1AD468855919D5688B611DD768855C1AD968896729DA68896B30DB688C7848DD68826025
DE68795216E068734D15E16861380DE268694311E46858310BE568532C09E7684A2507E9684A2909EA68573B11EB68553E17EC684F3E1DEE684D3A17
EF6849320EF1683F2609F2683C2208F4683B2007F56841280AF6684C3511F8684C3511FA68503C18FA68503C18FC684E3711FE68543E17FF68543F17
0069C79944026AC99A420369C6933A046AD0A2490669D4A9540769C98F31096AD096330A69D4A3470B69CE93320D6ADEBB6A0E69DEBD6E1069D8A443
1169DFBB68126ADBAB4E146ADAA4411569DDAE521669BF7B22186ADDAA4A196AE5C5761B69CF8F2D1C69E2B75F1E69DFAC4C1F6AE8C97B2169D18E28
226ACA87262369DFAB49256AC07A222769E0AD4C286ABE751D2A69D693292A69D693292C69E3B4572E69E5BA602F6AD6952E316ADFA8453269DEA238
346ADC9F363469E6BE663669DDA139386AE5B95D3969E3B2533B69E4B4563C69E6BB613D69E0A9443F69DEA237406AE3B2534269D5932B4369DA9A2F
456ADFA63E4669DEA2384769DA9F39496ACB85234A6AE0AA464C69DFAC4C4D6ADFAD4E4F6AC781215069CA8523516AB46A185269B66C19546AC57E20
566AE2B4575769DCA33C586AD89C365A69DCA33D5B69DBA0385D69DFB0545E6AE7C97B5F6ADEAA496169DAA13C6269DCA9486469D292296569D79E39
676ACF902D6869DAA5436A6ADEB35B6A69D9A4426D69D8A4436E6ADFBB696F69D69E3A7169D6A03E7269D8A84B7369D9A94D7569D9AD547769D9AF5A
776AD0942F796AD8AC537B69D39F3F7C6AD095307D69D19B3A7F69D5AB558069CE932E8269D5AB56836ACA8D28846ACC912D8669CB922F876AD0A044
886AC78B2A8A69C78C2A8B69B2721E8D69C88F2F8F69D0AB5B9069CC9C44916ACA983C936AC995389469CBA14D9669CEAD62976ACCA656996ACCA75A
9969CBA7599B69C698429C6AC38E329E69C29037A069AA6D1BA16AAF7420A26AC0903AA469AE7421A569C3A055A769C5A964A86AB8842DAA69C09D53
AB69C3AA69AD69BA8F3FAE69BB9345AF69B6852FB069B78C3CB269BB9D58B46AB3842FB569B1802BB76AAF802DB86AA6701EBA699B641ABB6A8D5213
BC69965F18BE698F5715BF69753809C069945E18C169A67B2FC369A8833BC56A9A6A1FC66A925F1AC76A94621AC9699A6E27CA69A07E3CCC699C752E
CE6A845215CF696F390BD06A75410ED169794710D36A7D4D13D46A926C2AD5698C631ED76A8D6B2FD9698D7138DA69886323DC6986672CDC6A866325
DE697C571BDF697B561BE16A7A581FE3695C340BE469572F0AE56A512907E66A5D380EE86A4B2607EA69543710EB6A5F502DEC6A564420EE694C3610
EF69452D0CF16942290AF269402609F4693A1F06F569462E0DF669472F0EF76949310DF9694F3B16FB694F3A15FC694D3611FD69543F19FF6A4F3611
006BC99B44016BC99940036BC79033046BD1A34B056BD3A64E076BD09A39096BCE96360A6BD298340B6BD5A03F0D6BDBAF560E6BDEB864106BD9A546
116BD89E39126BD9A03B146BCE8D28156BD69931166BDBA84A186BE0B255196BDFAF511B6BE3BA631C6BDBA13A1E6BE7C5731F6BE5BE68216BD18F2A
226BDFAB49236BD6962F256BD49129276BC47E22286BC882212A6BE2B0512B6BDC9B2E2C6BDD9F342D6BD4932D2F6BE5BB64306BE7BE65316BE8C26C
346ADC9F36346BD38E26366BE6BA5E376BE2AB46396BE5B5563B6BDB9A2E3C6BD9982F3D6AE3B3563F6BE2AC48406BE3B04E416BE1AA44436BE2AE4B
446BE5B75A466BE5B85C486BC17A20496BD08D294A6BE3B1504B6BE5BB614D6ADFAD4E4E6BA45610506BB16617516BB56B19536BBD751C546BD08C26
556AD49530576BDA9F38596BE2B55A5A6BE1B2545B6BDEA9455C6BE1B3565E6BE4BE6A606BE2B962616BDCA43F626BDDAA49646BD08F28666ADAA545
666BD3942E686BC480216A6BE4C5786A6BE4C5786C6BDDB0556D6BD295316F6BD49832706BDCAF55726BE0BD6E736BD69F3B756BD9AB51766BDAAE56
786BD09430796BD6A4467B6BD0942D7C6BD9B15D7D6BDCBC6F7F6BD5A64B806BD7AF5B826BCF9531836BC28324846ACC912D866BC78926876BCE993B
886BCB912F8A6BCE9B3D8C6BCB94348D6BBE80248F6BCEA149906ACFA552926BCB993E936BCFAB5B946BCC9F48966BD2B771976ACCA656996ACCA75A
9A6BCAA2519C6BC9A2529D6AC4933B9E6AC4953EA06BC2923BA16BBF892EA26BB57A21A46BBB852CA56BC5A258A76BC29D50A86BBE903BAA6BBE9342
AB6BBE9444AC6BBB8D39AE6BB17A24AF6BBA8E3CB16BB4832EB26ABA964DB46BB58837B56BB69044B66AB6944BB86AA6701EB96B9F681BBA6B935915
BC6B8F5514BE6A9E691CBF6B915A16C16B80460EC26B864D11C36BA17327C46BAB8C4AC66BA98B4BC76BA5833FC96B9D6E21CA6B885414CC6B9F7B36
CD6B956720CF6B895A19D06B6E380AD26B8D5F1AD36B835415D46B8E621CD66A825516D76B8E6F36D86B937B45DA6B896423DB6B886628DD6B825A19
DE6B805B1CDF6B754C14E16B7A561BE36B785821E46B74541EE66B623E10E66B623E10E86B4C2607EA6B4B2A0AEB6B604C24ED6B503E1CEE6B48310E
EF6B4D3814F16B40270AF26B3E2409F36B391E06F56A472F0EF76B4D3712F86B4E3A16F96B503F1FFB6B503C19FC6B503A15FD6B523D18FF6B4D3410
006CC79236016CC69134036CCC9636056CD2A349066CD4A54B076CD4A54B096DCC92340A6CD49D390B6CD296300D6CDEBA690F6CDDB157106CDBA94A
116CDCAB4C126CD99F39146CCF8E29156CD2912B176CD5952C196CE1B3581A6CE8C97B1B6CE2B3571C6CE1B0501E6CE2B1521F6CE3B75C216DDEA643
226CE1AB48246CCF8D2B256CD9982F266CCC8624286CC57E21296DB86F1C2A6CC781242C6CD28D272E6CAE61152F6CE1AE4E316CDFA43C316CDFA43C
336CC47C1F356DD9972B376CE5B353386CE5B454396CE0A53B3B6CE1A8413B6CE1A8413D6CE2A9423E6CE4B150406DE8BE64426CE3AE4B436DE5B353
456DE6B658466DE0A339476DE2AF51486DB569184A6CE3B04F4C6CE1AB464D6CD6952F4F6CB66B19506CBF771D516DC0781D536CD18D26546CDA992D
566CDFA844576CDAA03B586CE0AE4E5A6DE8C6745B6CE6C06C5D6CDCA1395E6CDCA23B606CDFAC4C616CDDA846626CD7962B636CBF7B22656DD79A32
666CD8A345686DDEAD4F696CDCA9496B6CDDAD4F6C6CDDAD516E6CD9A4426F6CD8A03C706DD59933726CDFB965736CD9A546756CDAAC51766DD8A546
786CD8A84D796CD29A397A6CC687277C6CDAB25D7D6CD8AE577F6CD5A347806CC98D2D826CCB9131836CCB8E2A846CCC922F866CC48525886CCD922E
896CCD95328A6CD1A2498B6CCD98398D6CC184258F6DCA9435906CC58A2A916CC98F2C936DCEA24B946CCB9D45966CCFAA5C976DCB9E47996DCEAA5D
9A6CCBA5559B6DCCA7589C6CC89C479E6CAF731F9F6DBA832BA16DB97F24A36CB67D25A46CBD882CA66CC29948A76DC09340A86CC19949AA6CC3A25A
AB6CC19F56AD6CB98831AD6CB98831AF6CBB9140B16CB88935B26DB88C3BB36DB78C3AB56CBC9F5CB66CB48837B86CAE7C28B96C9C651CBB6C83460E
BC6C965E17BD6C976018BF6D915915C06C733508C16D895012C36C8D5615C56CA98947C66CA17429C76CA2772DC96DA78745CB6C905E19CC6C95641B
CD6C743D0CCF6C956820D06C804E13D16C875716D36C825315D46C906621D66C6E3C0CD76C8A6120D96C8F6F31DA6C907741DB6C88601DDC6C876222
DF6C7B5417E06C836A37E16C7F6026E26D7D5E25E46D795921E56C74551FE76C57310BE86C4A2306EA6C4F2D0AEB6D5F4419EC6C5C471EEE6D4B3410
EF6D4C3814F16C472F0DF26C452C0CF46C371C05F56C41280AF66C4E3A16F76D4F3E1DFA6C4F3915FB6D503913FC6C513D18FE6D533C14FF6C513811
006DC89539026ECE9D42036ED3A954046DD4A953056ED3A143076DD19631096ED6A1400A6ED7A3450B6ED49D3B0D6ED79F3B0F6ED8A03C0F6DE0BB67
116DD29939136DD79A30146DD1912B166DDCA43F176DDDA743186EE4BB631A6DE2B4591B6DE3B85F1C6DE3B75C1E6EE2B04F1F6EE2AF4E216EDB9E36
226DE3B355246EDB9B2F256ED9972B276DC68022286DD5922B296DB86F1C2B6ECE88242C6ED3902A2E6DB56A192F6DD69228306ED79328326EE5B250
346DD38F28356DD9972B366DE4AF4C386EC98221396EE4AF4C3A6EDE9E323C6ED797313D6EE1A53C3F6EE3B050406EE7BB5F416EEAC36C436EE5B454
456EE3AE4A456DE6B658476EC27C25496DE1A8414A6EDE9F334C6ED292304D6DCF8A274E6DBA701A506ED28D26516DC0781D526DC98322546ECF8B26
566ECC8826576DCC8A29586EE1AC495A6EE1AD4A5B6EE4BA605D6EE5BC655E6DDCA0375F6EDDA23A616ED89C37636ED69A35646ECF8D27656ED9A03C
666DDAA341686EE1B75F696EDAA13D6B6DDDAB4C6C6DE0B8626E6DDAA5446F6EDBA949706EDCAD50726ED49730746ED39731756ED9A544766DD8A546
786ED59F3F796DD9AA4E7A6ED39F437C6ECA8C2B7E6ED5A1417F6DD6A649806ED1962F816ECD912D836ED39E3E846ED19B39866DD19F42876DC58729
896EC98E2D8A6ECD94308B6DD2A54E8D6ECE9A3B8F6ECC9636906ECE9D42916EC99234936ECB993E946ECB9A3F966ED0AE61976ECFAB5D986ECB9E48
9A6EC99A429B6EC793379D6EC99F4B9E6EC9A14FA06EC59742A16EC39137A36EC29036A46DB0741FA56EB57C24A76EC19440A86DC29A4AAA6EBB872D
AB6EBC8B33AD6EBE9648AE6EBB8B35AF6EBD9648B16DB68229B26EB98D3CB36EB99041B56EB88F41B66EB68A38B86EB79146B96EB69149BB6D975E17
BC6E86490FBD6E7D3E0BBF6E955D17C06D80440DC16E935C17C36E8F5815C56E834A10C66EA06E1EC76EA27121C86DA27527CB6E9D732BCC6D8C5A18
CD6E95641BCE6E9F7831D06E95661CD16E966A21D26E91641DD56E845617D66D8E6725D76D916D2BD86D957F4ADA6E8B6421DC6E896322DC6E896322
DE6E8C7847E06E825F23E16D81622AE26E7E5C21E46D795921E56D785C27E76E6E4D17E86E664515EA6E4E2A09EB6E56350DED6D553D14EE6E523B14
F06E472F0EF16E4C3815F26E452C0CF36E3E2409F56E432A0BF76D4F3E1DF86E4F3B17F96E503F1DFB6D503913FC6E503A15FE6E533F1BFF6E55401A
006FCC9E46016FCB9B42036FD6B15F046FD3A145056FCA9135086FD7A446096FCD8F2C0A6FD59D3A0B6FD094320D6FDAA5430E6FDBA747106FDEAE51
116FDFB256136FD89B34146FC88425156FDDA745176FDFAA47186FDDA33B1A6FE5BC631B6FE2AF4F1C6FE3B3541E70E3B2511F6FDFA339216FDFA33A
226FDEA33C246FD18D28256FCC8624276FC47C1F286FD5932C296FD5942F2B6FDC9C302D6FE1A3372D6FE1A3372F6FD48F28316FD8942B326FE0A339
336FD7942B356FCC8828366FE2A73E376FD28E29396FDEA33C3B70EDCA773C70E8BA5D3D6FE3AB443F6FE9BD62406FEBC46E416FEDCD7C436FE8BB5F
446FE5B453466FD6922A476FD38F28496FD8952A4A6FE3AD484B6FE2AE4E4D6FBD731B4E6FAD60144F6FD6942C516FC37B1F536FD4912B546FCF8A24
566FDDA645576FE3B150596FE4B6595A6FE5B85D5B6FE4B75B5D6FDEA43C5E6FDDA138606FE0AD4C616FD8982E636FD69428646FD6952D656FDCA543
666FDDA641686FE5C473696FDFAF516B6FE2BA646C6FDEAC4E6E6FE0B75F6F6FD2922A706FCC8B28726FD49935736FDEB45C756FD599307670D79D37
786FC987257970BC771E7B6FB46E1A7C6FB6711C7E6FD9AD547F70D19B3F806FD5A346816FD29731836FD19936856FCC8D28866FCF9430876FC58524
896FD2A1458A6FD09C3D8B6FCF9A3B8D6FC386298E6FCA8F2D906FC5892A926FCD9C40936FCC983A956FCC9A3F966FC78F2F976FC48D33986FD1B065
9A6FD1B36B9C6FCAA04C9D6FC7973D9E70C69236A06FC38E32A16FC18D33A270B77C21A46FB47A24A56FC1923EA76FB37C28A86FC39948AA6FBD8A30
AB6FBE8F3AAC70BD8D36AE70B98429B06FBA8C37B16FBC9547B26FB6842DB36FB48028B56FB88D3CB76FB3822CB76FB3822CB96FB48838BB6F8B4F14
BC6F8F5413BD6F7D3E0BBF6F9C651AC06F925915C26F7C3F0CC36F83480FC46F8E5715C66FA57627C86FA6833FC96FA88845CA6FA47F38CC6F9A6D25
CD6F8D5B17CE70875314D06FA08040D26F95681FD370987028D46F906622D66F916821D76F95773AD96F865B1BDA6F8B6320DB6F885F1CDD6F8B6D31
DE7089682AE06F7E5719E16F846730E36F7E6027E46F7A571CE66F745218E76F73541FE86F725C2FEA6F55310BEB6F57350DED6F5C4013EE6F4E330F
F06F452D0CF170452D0CF26F3A1F07F4703E2408F56F49310EF76F4B340FF86F4A320FF96F4D3611FB6F503B16FC6F52401CFE6F513A14FF6F4D3512
0070CDA14B0271C48B300371D19E3F0470CE95330671D7A84C0770D6A4460971DBAD520A71D397310C71DDB0560D70D49B390E70DCAA4B1070E0B55C
1171D8982E1270DA9C311470DFAC4C1670DB9F391670DB9F391870E0AC4A1970E7C16C1B71E2AD4A1D70D695301E70E3B2512071EBC9772171E8BD64
2271E1A73F2471E3AC472571DC9B2F2671CF89252870D18D2A2970C37A1E2B70DA972A2C70BB701A2E71CB84232F71C881253070E0A1343170DFA136
3471D9952B3571CF89243670DA972B3870CA83213971D18C273A71E4AB443C71E3A93F3D71E7B5543E70E6B85B4070E6B24F4270E7B5544370E6B453
4470E4AD474671D18D2A4771E1A8434970E3AF4D4A71A2520F4C71AF62154D71AA5C134E71DB982B5071C880215171CA82215370D691275471DC9E35
5671DFA43D5771E4B2525871E3B2525A70E3B2525B71E6BC625D71E1AA455E71DEA33A6071DEA53F6171E3B5576271CF8D296471D9A54A6570D49939
6771DC9F356871DCA23C6971DDA5416B70E0B45A6D71D89C356E70E3BD6A6F71DA9E367071D08F297271D79F3E7371DBA8487571DAA7487671D8A03E
7771CE8F2A7970BC771E7B71C17D207C70CA8A267D70C27F217E71AE66178070D3A1468171AF69198370D6A84D8570C686248671CF95328871CE912B
8971CF94308B70D19F428C71CC92318D71C789278E71CA8E2C9070C68B2A9171CC93309370C8902F9471CFA24A9670C88F2E9771CB9B419871C68E2E
9A70D0AE619B71D2B56E9D70C7953A9E71CCA554A071BD8224A171BA7F23A270B77C21A471C69B47A571C49742A771CCB371A871C49947A971C09038
AB71C0923DAD71B88126AE70B98429AF71B57E26B170BC903EB270BA8C38B370BB9345B571B68734B671B4822BB871965A15B970AA7420BB71B58C3E
BC719F681BBE71945A16BF71905614C1707B3E0BC27180430DC37180440EC471A47221C6719F6D20C870A88540C970A98A49CB708D5816CC71946219
CD718B5716CF70986B22D070A07F3DD2719F8041D3719B7631D471987029D570987736D771926923D871926A24DA71906C2ADB708C6622DD70876222
DF70835B1AE0707E571AE1717F591DE3707E5C21E3707E5C21E6717A5E2AE6717A5E2AE9706A4B19EA715E3B0FEB71482205EC71614416ED71634E24
EF704E3711F170452D0CF2714C3714F4703E2408F5713E2408F6704D3A19F8714F3C1AFA71503C17FB714F3A15FC71513D18FD7153411EFF71513811
0072CFA6520172D1A7520372D7B15D0472D4A2440672DAB0590772DEBC6C0872DEB8650A72D79F3B0C72DFB35A0D72DFB2570F72DCA8471072D1912C
1172DBA3411372DB9D321472DFA9451572E3B5591672C47E211972E4B4561A72E0A63E1B72E4B3541D72E0A53C1E72E2AA431F72E3AC482172E0A43B
2272DFA33A2472E09F312572D692282672BD721B2872CA85262A72A959122B72DC9A2E2C72D9962C2E72CE88262F72C77E203172DEA23E3272D38F2B
3372D792293472E3AA453672C2781E3772E6B24F3972CE86233B72EBBF643C72EBBF643D72EECB773E72E5AC454072E6AF4A4272F1D68A4372E6B04B
4472EABE634672D090344872E1A9444972BC711B4A72B062154B72C57C1F4D72BB701A4F72B76B185072B96E1A5172D9982E5372DA9A335472DFA136
5572E4B1515772E2A9425872E4B2525A72E4B3545B72DE9F325D72D8962C5E72E0A63F6072DFA53D6172DCA33E6372C680226472DB9F376572E0AC4B
6772DFAB486872DFAB486972E1B0526B72DCA8486C72CB87246E72DDA7447072D89B327072D89B327272E1B9637472D4962F7472D4962F7672D9A341
7872DDAF557972DBAB4E7B72CE902B7C72B16A197D72A055117F72B56F1B8072A961158172A157128372B5701B8572CF932F8672D6A74D8772D29A36
8872D197328B72D19E418C72CF9A3D8D72CA8D298F72A863178F72A863179172C387289372CB93319472CD9B3E9672CE9F469772CA93339972BA7D25
9A72C892339C72CB9D469D72CCA24F9E72C69134A072C28828A172A76719A372AA6A1AA472BC842AA572C79F4EA772C69F4FA872C3953FAA72C08F37
AB72BF8E36AC72C39E51AE72BD8D35AF72BB872EB172B9872EB272B8842AB372BB903EB572B37E25B772AB731FB872A0671BB9729B6018BB72B28636
BC72884A0FBE72A67120BF72915714C072A67221C27280430DC3727E420CC472AA7F33C672905916C772A87E31C972A67C31CA72AB9051CC729E732A
CD72A1772DCF7296661DD0728F5E19D27296681FD27296681FD5729E864ED6729C8147D772946E29D872926922DA72885C19DB728F6B29DD727D5015
DE7288662AE072876425E172896F3AE37283662FE47280622AE572806735E77276551CE87275551EEA72623F11EB7257330CEC72522F0CEE724A2909
EF72553B12F172402609F272472F0DF472442C0CF572442B0BF7724E3A16F8724E3A15F9724F3C19FB72513E1BFC72503913FD72544423FF72533D16
0073CFA6510173D3AC590374DAB7670573D7A64A0674D9A84B0774DDB35C0974DDB1570A73DAA7460B74D2922B0D73E2BD680E73E3BE6B0F74D7982E
1273E1B0511373DDA33C1473E0AA461573E2B1521773D5942D1873E2B1511A74DEA33C1B73E1AA461D74EAC36D1E73DB9A2E1F73DFA43F2173D5922C
2273D4922D2373E5B1502574BE741C2774C77E202873CD86252A73A2510E2B73C67E242C73E1A3382D73E5AE482F74DF9D2F3073D18A243273C77D1F
3374D48E263473D08B2A3673D38D253873E4AB453973D08A263A74E19E2E3B73EBBF643D73E4AA403E74E6AD454173EABC5E4273E7B34F4373E7B24D
4473E6B14C4674EECC7A4873C37B214874C980204A73C0761C4B74C0761C4D73CB84224F74D089244F73CF88235273D894295373E2AA455473DA9930
5673D794295773E6B7595873E4B14F5A73E1A73E5B73E4B14F5C73D999315E73DC9F366074C0781E6173C27A1E6373D7972F6474E5BB616574E4B558
6774E9C8776873E3B75C6973E1B0516B74C683266C73D799316E74D18E266F73CE8B267174D391297273C986247374DBA33E7573D295307674D89F3D
7873DDAF547973DDB1577A73DCAE527C74D8A03D7D73BF7C217F74D69D378074DDB5608273BB79238374D299378473AE67188673C888258774CA8B28
8973BB7A228A73C484248C73B4711C8D74A963168E73A25B149073B7761F91749B53109373CC94339573CD9A3D9573CD9A3D9774C588259873CEA654
9A73BC7F259C73CDA4509D73C895389E73CCA24EA074BE8427A174B1731FA273B0721DA473C59843A673C79F4DA773C69D4BA873C9AA61A973C49D4D
AB74C1913BAC73BE8B32AD73BF8E37AF74BE8F39B173BB8A33B273BB8E3AB473BA8B36B573B47F26B674B7842DB874A06519BA73A56C1CBB74A56E20
BC74995F17BE74925714BF74A0691BC1738B5012C27380430DC3748A4F12C574A97F35C673925D1BC774966119C9749D6B1FCB73A3792FCC74A5803A
CD739D732ECF748D5A17D0739A6F27D174855113D3739D7935D4739E8143D674976D24D774976F29D873987B3EDA73937132DB74906B28DD73835717
DE747D5116E07388672AE17387682DE274876B33E473836A37E573826D3CE77374521AE97472521CE97472521CEB74644211EC745B380EEE7356370E
F0734C330FF1734B3817F2734F3D1BF474462F0EF57347300EF6734B3511F8744E3813F9744F3A15FB734E3712FC734D3611FD7352411EFF73553F18
0075C790320175D1A7540375DCBB6C0474D8AC540575D6A1410875DFB9640975E0B8630A75DDAD4F0B75D6972E0D74E3BF6C0E75E3BC661075DCA23B
1175DB9E351375DEA5401475E3B3541675CA85261775D6942D1874D696311A75E0A1351B75DA9B331C75E6B4541E74D08C292074E4AF4A2175E4AD46
2375C47B1F2475D28B252574BE741C2675BD721B2875D893282975C67D1F2B75C2781D2C74C0751D2D74E6AF4A2F75DF9D2F3175D38D273275CD8422
3375DD982A3575C67D203675D28B243875E2A2343975C67C1F3B74E7B24E3C75E8B34E3E75E8B24C3F75E5AB414075E5AA3F4175E3A2334375CF8723
4475C0741C4675F0D1814774DE9F374875D694314A75BC701A4B75C1761C4D75E2A53A4F75C882265075E5AD475175DA992F5374E4AC455475E7B554
5575E7B7575774E0A3365875EAC1685A75E2A9415B75DC9B2F5C75DD9E345E74BF761F5F75D6932A6175E3AF4C6274DEA23A6375EAC8766575E5B85C
6775EACB7C6875E6C06A6975D2912C6B75C57E206C75D08C256D75B9701B6F75C984227075C781217275D99D347375D5952D7474DBA23D7775DAA23D
7875DCAA4C7975D79B337B75D79F3C7C74D8A03D7E75DAA94B7F74D69D378075DEB6628175DAAA4D8375C887248475D49F408675964A0D8875A05712
8875A057128A75C686248C75A55E168D75C485268F75CD912B9075BA79209175AA65189375CB8F2A9475CD97369675C68A279775C88E2E9875B5741D
9975C082239B75CDA0499D75D3B7709E75CCA14D9F75CEA757A175AE6F1CA375C38D2FA475C49239A574C28E34A675C49034A875C39239AA75BB852C
AB75BE872AAC75C1933DAE75C49F52AF75C0923EB174BB8A34B275B6812AB375BD913EB575BD9445B674B7842DB875985C16B9759A5E17BB75B27F27
BC75A36B1CBD75A56E1DBF75A46E1EC075AB7825C27581440DC3748A4F12C475945C16C675A37122C775A47427C975A57627CA75A77C2FCC759D6C1E
CD759E6F21CE75A27930D0758B5817D1757E4810D3749F7E3DD4758E601DD67599732DD7759D8349D87597722EDA748B601EDB75916A24DD758B621E
DE75875E1BE075886425E175886729E275886A30E47583652CE5757F5D22E7757D622EE97574531AEA75603B0EEB755C370DEC75684714EE7557360E
F0755B4720F1744A3310F2754F3F1EF3754F3E1CF5754A3411F7754E3A17F8744E3813F9744F3A15FB744F3912FC75452C0DFE754D3510FF7455421D
0076C2882E0176D2A8530376DAB25E0576DCB35C0676DAAB4E0776E0BC6A0976E1BC690A76E1B9620C76DA9F370D76E0B0530E76E1B1531077E3B75D
1176E1AD4B1276E2AF4E1476E6BE671676C57E231777D697341876E3AE4B1976E9C1691B76E4AE4A1C76E7B85A1E76E2A63B1F76C47C222176DF9E31
2276D6922B2476D089242576B669182676CC84222876C47B1E2977C47A202A76CE86232D76DD9C322E76B466162F76BE721B3077CB82213276D18A24
3377C0741B3576CD85243676D189243776CA82233976DE9A2B3B76DA962C3B76DA962C3D77D28B243F76EDC2674076E5A83C4277E1A33A4377D18C2B
4577E8B34E4676EABC5D4876B669174876B669174A76C57C1E4C76CE88264D76C980204E77E3AD4B5076D893295176EABD605276E6B04B5476E1A235
5576E7B6555776E4AD475976E4AD485A76E1A63D5B76CF8B2A5D76CC87275E77E0A53E5F76DA9A316176E2AC486276E5B6576376E4B3536576EAC977
6776E0A7416877E3B3546976DDA1396B76B167176D76AF63166D77BE751D6F76D89E3A7176C984227277AF65167476C580217577BD761E7677C58022
7877D597317977D89D367A76BE7A217C77C582237D76D8A3427F76C787288176DAAB4F8176DAAB4F8376D295308576C889288676CB8F2E8776C58528
8977D299368B77D196318B76D4A0428D77D197328E76D6AC559076CC902B9176C4882C9376C283259476CF9C3F9676BD7E229776C082249976C58928
9A77C286289C76C8902F9D76D2B2689F76CDA451A076BE8225A176BA7D23A376C59031A476C28A2AA576CCA85CA776CCAD64A876C59740A976C08A2D
AB76C7A356AC76C19037AE77C49E4FAF77BE8D36B176BF9340B277C5A863B476BE9546B576BB8C36B676BE984CB876A86F1DBA76B27D25BB76B07C27
BC77B3883BBE769F671ABF76A1691BC176985F17C27685480FC37682460EC476894E11C676905715C776A26F1FC976A47423CA769E6B1ECB76A5782A
CD76A1762ECE76A37A30D076A0762CD176956720D3768A5716D477916019D6769A7734D776946922D876946A22DA7695702EDB76926B26DD768D6725
DE7688601EE076865E1CE1778A682AE276866324E476856933E676836E3EE776806A3AE8767D6736E976785D28EB766F4E18EC76613E10EE76604214
EF77654C20F17655411CF2764E3915F4774F3D1CF5774E3C19F6764B3513F8764E3B18F9774C350FFB764E3915FC76482F0DFE774A310EFF7755411B
0078B375270278D8AD560378DDBA6A0477DCB45F0678D49A370778D8A5480877DAA5420A78E1B8600B78DBA23D0D77DEA9470E77DFAB4A1078E8C471
1177E7C16C1278E4B4551478E4B4561578C882221778E4B1511877E0A63E1A78E7B5551B77E0A3371D78E0A1371E78DC992B1F78CD86232177E3A943
2277DFA1382477C57B1F2578B366162778B364162877B668172977C47A202B78D088232C77DB982E2D78CA80202F78B364153078C67B1E3277D38B24
3378DC96293578B96C183677DD98293777DB982D3978CA82253A78EABA5A3B77C2771C3D78C77D1F3F78E6A93D4078E3A4384177E2A2354377D18C2B
4578E6AA3F4578E6AA3F4878C2761C4977AC5D134A78DB982E4B78C87E1F4D78DD9C334F77E4A73C5077E8B5525177EABC5E5277E8B7565477E7B553
5677E7B4525778EBC0665878E7B7575977E2A9455B78CB85265D77E5B04D5E78DD9D335F78E6B6576077E3AE4B6278E2A83F6378E4B04E6577E6BA5F
6778E5B6586878E6BB616A78E7BF686B78CF8C2A6D78CF8A256E78C57F206F78DA9C357178DA9E367278C782237377AB5F147578BD761D7677C58022
7878C885257977D89D367B78D493297C77C582237D77C27D207F77C582238078D298368277D499328377D1922A8478BF7C228677D6A03E8778D8AA4F
8977D299368A78D399358C78D097368D78C788268E78D197329078D096329177B3711F9377C98F319578CB8E289677BC7C229778C68A2A9978C48828
9A78CD993B9C78CD9E459C78CD9E459E77CEA34EA077B77A22A178BD8124A378CCA24FA378CCA24FA577C38D30A678C48C2DA878C38C2EA977C28E32
AB77C8A65AAC77C59B49AE78BF8B32AF77BE8D36B078B98329B278C39F53B377C19B4DB578C8B87EB677BF9A4EB778C09F56BA78A46A1BBB78A66D1C
BC78A1671ABE78A0661ABF78AD7822C1779C651BC2787D3E0BC37882450DC578884D11C678884E11C8789B671EC978AA8237CB78A37323CC78A6792B
CD78A57A2CCF78A3792DD078A2772BD178A07529D37894641CD477916019D6779A7531D778966A20D978936720DA788C5E1ADC78916922DC78916922
DE78927235E0788A611DE17888611EE3787E571CE478835F21E67882662EE7787C591DE8787B5B23E9787B612DEB77755B2AED776C562DEE786B5325
EF78675126F1785B441BF277514222F378503F1FF5774E3C19F6784D3812F8784F3D1DF9784B330FFB784C3512FD78503B16FD78503B16FF7755411B
0079B578270179D4A246037AD49E3F0479DAAB500679A9631C0779B46E1E0879A65D170A79E4C16E0B79D396340D79E0AC4B0E79E6BE681079E7BF68
1179E0A73F1379D8962C1479D08C291579D28E271779E2AA461879E6B3521979D897301B79EABE621D79EABC5E1E79E7B14D1F79D893292179DA9529
2279D993282479C67C1F2579CE85232779BE721B2879D18A252979C67B1E2B7ABE711B2C79DA95292D79AF5F142F79CF86223079AC5C123179C57A1E
3379E19F323579B769173679D790263879D28B25397AD38D293B79E6A7393C79C2761C3D79CD83213E79DF9C2E4079D28C284179DF9C2F4379E1A643
4479E9B34C4579E9B44F4779C67C204979A856104A79C87F204B79E3A9424D79E2A1334E79E6AC425079E9B7565179E7B14A5379E3A73E5479E09F33
5579E8B5535679E4AF4D5879E09D2D5979CF88245B79C8832A5D79E2A4385E79E2B0525F79D9972F6179E3AB456279E6B7586379E4AE4A6579E8BF65
6779E6B95D6879E5B75A6979E4B3536B79CB86236D79C27B1F6D7AC37B1F6F79C37B1F7179D18F2B7279E3B85E7479D49A3C7579BD751D7679D89D37
7879D391287979CD8A257A79DCA8487C79CD8B267D79BF7A1F7F79DAA5428079D79D378179D59B368379D9A5458579D8A4448679D499338779D19A3A
8979D091298A79D6A2438B79CA8D2C8D79D29A388F79D19A3A9079C688299179CE97389379A761169579CF99389679CF9E439779BF7F219979C9902F
9979C9902F9B79CB96389D79CFA24B9E79D3B367A079CDA555A179C18629A379CA9F4AA479C69132A679CBA251A779CAA251A879C79841AA79C59740
AB79BF882CAD79B87E23AE79C39641B079C1933DB079C1933DB279C39E51B479BF9442B579B6832DB679BD913FB779C09E54B979B98B37BB79945714
BC79965A15BE79AC7723BF79B48634C0799B6219C2798C5012C3798F5413C579945B16C6798E5514C7798C5213C97999641ACA799A671FCC79A37527
CD799E7129CF79A47C32D079A88A4AD179A37E37D3799B712AD4797D4710D6799D7833D7799B7736D979936820DA79966F2ADC79977A3DDD79916924
DE79906E2FDF798E6724E1798C6A2BE279896626E47980581AE579825E20E7797F5F24E8797D602AEA797A612EEB79765925EC7970521DEE796A4C18
EF79685023F1795F4A22F3794E3A17F3794E3A17F5794F3D1BF6794C3611F8794E3A17FA79482F0DFB794C3611FC79513E1BFE794A310EFF794C3412
007BCC9332017BD7AA51037AD49E3F047ABD7E2B057BD8A443087AC98727097BB56D1D0A7AE1B3570B7BE0AE4E0C7ADFAB490F7BE5B75A107BE3B14F
117BE1A942127BE3AF4B147AC88122167BE0A43E167BE0A43E187ADFA2371A7BD8932A1B7AE1A53B1D7AECC2671E7BD492311F7BE6AC44217BE2A337
227BC2781F247BD7922B257AD08A29267BBF731B277BD68F26297BD58D252A7ACF86232C7BD891272D7ADF9E342F7BC2761C317ABF731B327AD18925
337BC5791D357BD69029367BC4781E377BE4A63A397BE8AD423B7BEEC1633C7BCB83243D7ADE9A2D3E7AD58D26407AD99328417BE29E2F437BECBB59
457BF0CF7F467BDA9328477AC87D1F497ABD701A4A7BE9B14A4C7AE7AE464D7AE6A93D4E7BE8AF464F7BF1CF7C517BE8B24D537AE09F33547ACA8325
557BDC992C577BC3791D587BCE86225A7BD7932B5B7BE8B4525C7AE7B24F5E7AD9962D5F7BEABD61617ADE9F36627BE7B656637BE9BD61657BE8BB5F
667AE9C36C687BE5B352697BE9C26B6B7BE0A7406C7AB66C196E7BCC87236F7AB96F1A717BDEA33B727ADA9C34737BD3912B757BD18E29767ADB9E35
787BDFAD4C797BDEAC4C7A7BD89B357C7ACC89277E7BDEB0547F7BE3C06F807AE0BA66827BDAA747837ADAA646857AE1C275867BDFB966887AD6A242
897BD9A94D8B7ACE902A8B7BC182298D7AD39C3B8E7AD9B362907BD29A37917BCF993A927BB4711E947ABD7C21967ABA7920977ACB9231997AD0A34C
9A7ACB912F9B7ACFA24B9C7BBD822B9E7ACD9E44A07BB77922A17AAA6819A27AC68E2DA47BCA9940A57BCFAD61A77ACBA351A87AC39037AA7BC4923A
AB7AC59843AD7BBE882DAE7BC7A151AF7BBC8428B17BBF8D33B27BC7A760B47BC29C4EB57AB9842AB67AB88329B87AC2A662B97ABC9344BA7AB7852E
BC7AA66D1CBE7B83430CBF7AA46C1CC07BAF7B25C27BAE8033C37B935815C57A8B5012C67A915815C77B9C651BC97A955E17CA7B7C400CCC7AA0732B
CD7A96631DCF7A99671DD07AA57F37D17BA1762DD27BA2782DD47A8C5C1BD67B9A6D23D77B92631DD97A93671FDA7A90631CDB7B96702ADD7A916B27
DE7B947435DF7B8C621EE17B8C6624E37B8B6C30E47A815A1BE67B846428E77A81642CE87B7F5E24E97B7E612BEB7A775923EC7A765E2EEE7B715B2D
EF7B6D562AF07A67542CF27B594117F47A4D3712F57B503F1FF77A4D3916F87B4F3B16F97B47300FFB7B4D3714FC7A524221FD7A4A3312FF7B523B15
007CC99134017CD6A64A037CB97725047CCF9231057CCA8A2A077CDAA13D097CC884260A7CDFAE500C7CEACC7F0D7CDEA43D0E7CE2AF4D107CE0A63D
117CE1A73E127CDFA237147CD7952C157CCF8B29167CE3A841187CE0A0331A7CD28C261B7CD58F271C7CE0A0341E7CE4AD4B207CE9B756217CE6AB41
227CD79128247CE1A33A257CB56616267CC5791E287CCF8623297CC77C1F2B7CBC6F1A2C7CE29D2C2E7CCC82212F7CC2751C307CC0731B327CCF8522
347CE8AA3C347CE8AA3C367CE09C30377CE9AF44397CEBB54F3A7CD891273C7CEEBF603D7CDC98303F7CCB8121407CD58D25417CCC8221437CEAB44D
447CE9B24D467CCF8522477CC0741B487CC1751C4A7CE7AB3E4B7CE8AD424D7CE7AE474E7CE7AB41507CE7AB41517CE6AB40537CE0A33C547CDB9C38
567CDFA441577CE7B14A587CE7B6585A7CEBBF635B7CE9B8575D7CD7942E5E7CD6932E607CE7B452617CE5AF4A627CE7B553647CE6B24F657CE4AD47
667CE7B657687CD7952D697CE8BD626B7CE2AC486C7CD692276D7CD7942A6F7CE1AA46717CDDA139727CDFA741747CDEAA49757CD39027767CDEA640
787CDEA742797CD8992E7A7CDEAA477C7CD3942F7D7CD9A4457F7CDBA541807CD0912E827CD39630837CDAA544847CDCAE52867CE0BC6A887CD8A240
897CDBAE548A7CD69D398B7CD9AB508D7CCF922C8F7CD09839907CD5A446917CD19733937CC68827947CA76015957CB36F1B977CCC922E987CCE9735
9A7CCE9A3D9B7CCD993C9D7CD2A9569E7CD2AB599F7CCB9639A17CAC6A19A37CCEA653A37CCEA653A57CC8973EA77CC69133A87CC7953AA97CBD8124
AB7CBA7F24AD7CC69C48AE7CC7A051AF7CC08D32B17CC59E4EB27CC29745B37CBF8F39B57CC09543B77CBD8E39B87CBD9240B97CC5AD6DBB7CB68229
BC7CAD7723BE7C965915BF7C905312C17CA0671AC27CA7701EC37C905413C57CA7711EC67CA6711FC77C9D661BC97C986118CA7C7E420DCB7C7F430D
CD7C976219CF7C925E18D07C915E1AD17CA7833ED37C9E7127D47CA27D36D67C895615D77C8E5E18D87C9B752FDA7C90631CDB7C997735DD7C946D27
DE7C8C611DE07C8E6622E17C8D6928E37C8C6E33E47C8A6C32E57C7D5519E77C877242E87C806026E97C7B571AEB7C7B6433EC7C786030EE7C705523
EF7C6E582CF17C62481BF37C564523F47C503F1DF57C504121F77C50401FF87C4F3C19FA7C4B3411FB7C4D3713FC7C503D1AFE7C4A320EFF7C543F18
007DC1862E017ED5A03F037EC68629047DC07D25067DD89D35077DDEAE52087DD69A360A7DB8711E0B7DC27D220D7EDA9B310E7ED18E2B0F7DE0A43B
117DD6942E127DE5B14E147EE0A948157EE3A73D177ECF8824187DCC85241A7DC077211B7DB366171D7DD38D261E7DE6AE481F7DD9962F217EE9B14A
227ED7922C247DCA8020257EC4781D267DC97F20287DBA6C18297DC0731B2B7DD188232C7DD58D252D7ED188232F7DAB5911307EAD5B12317EBD6F1A
347DE9AE42357DEBB54E367DD28A27387ED28823397DCB81223A7DE9B5543C7DECB9563D7DEFC3653F7DD79029407EE09B2C427DE9AD41437DEDBB59
457DD18C2D467EC67A1E477DBA6C18497EEAB1494A7EEDBB594C7DEBB8544D7DE19F314E7DE3A439507DE09C2C517DE5A435527DDB972D547DD89127
567DE6AE47577EE7AC42587DE8B14A5A7DEEC9725B7DEABB5C5D7DE3A4365E7EE4A83E5F7EE7B24D617EE4A63A637DE4A93F647DE7B553657DE5AE48
677DE7B757687EE3A9426A7DE5B2516A7EE4AD486C7EE6B85A6E7DE0A43A6F7DE1A942717DCF8A26727ED6932A737DD5932A757EDC9B2E777DE0AB49
787DDCA139797DE0AD4D7A7DDDA43E7C7ECA88277D7DDDAF567F7DDEAC4D807DDAA648827DD49732837ED9A13D857DD8A03C867DCD8F2E877EDBAA4D
897DDAA94B8A7DD8A3438B7DD7A2418D7DD1932C8F7DD19735907DD5A54A917DC58527937DD8B05C957EC58626967DB97720977DB17123997DC68A2B
997DC68A2B9C7DC386289D7DCE9C3F9E7DCC983B9F7DC99439A17DB9791FA27ECEA24DA47DCA973CA57DCEA858A77DC79235A87DC48C2CA97DC79439
AB7DC49238AC7DC89F4DAE7DC0892CB07EC8A559B17DC49845B27EC2933DB47DC5A358B57EC39D50B77DBE903BB87EBE923FB97DBE9545BB7DB88730
BC7DB7852EBE7E85440DBF7D9A5E17C07D9B6017C17D975C16C37EAF7D2AC47D9B6218C67E9B6319C77D9F691BC97D935B16CA7DA47222CC7E915A16
CD7D80450ECE7D7E440ED07D8F5A16D17DAA8F50D37EA2782ED47EA27B34D67D9E7327D77D996C20D87E9E7C3BDA7E8A5A17DB7E936720DD7D95712E
DE7D8D631EE07E875C1BE17D8F6E2EE37D8D6D31E47D896626E57D876528E77D88713FE87D836730E97D7D591CEB7E7D6532ED7D745620EE7D70511C
EF7D6E5322F17D624616F27E5F4619F37D5A4B28F57D503F1DF67E4F3B16F87D503F1FFA7D472F0EFB7D524222FC7E503B18FE7D462C0CFF7D564625
007FCF9E46027ECF983D037FC38127047FBD7923067FD0902C077FD79B34087EDFAD4E0A7FE4B95E0B7FE7C06A0D7FE4B2520E7FDFA033107FE6B758
117FE5B04D127FDEA036147EE0A948157FE3A539177ECF8824187EDB9A33197FE6AB421B7FE8B5531C7FDC9D391E7FE9B7591F7FE5A73B217FE8AE45
227ED7922C247FDC9A31257FC97F20277FD38A24287FAA5911297FBA6B182B7EDF992A2C7FDE9A2E2D7FE7AB422F7FB66616307FBD6E19327FC5791D
337FD18825347FDB9427367FEAB148387FC2751C397FCF86253B7FEAB14A3C7FE09C2F3E7FDB962E3F7FDD982D407FD9932C427FDA932A437FEDB853
457FDF9D34467EC67A1E477FB86A18497FEAB24A4A7FEEBE5D4B7FEEBF5E4D7FE7A7384F7FE9B149507FEAB44E517FEAB54F537FE6AA3E547EDA9428
557FDD982C577FDC9930597FC97F205A7FCF87255B7EE6AA405D7FD993285E7EE4A83E5F7FE6AC44607FE6AC44627FE6B14E637FE4A83D657FE4A83E
667FE7B452687EE3A9426A7FE3A9416B7FE2A8416C7FE0A2366E7FDD9E346F7FDD9E32717FE2AD49727FE4B354737FE4B557757FE2B153777FD9992E
787FDB9C31797FE6C06B7B7FDB9E357C7FD89A317E7FE3BC667F7FDEAC4B817FDEAB4B827ED9A13D837FD9A13F857FD9A443867FDFB55E877FDBA94A
897FD9A3418A7FD79F3B8C7FD8A3428D7FD1932D8F7FD7A546907FD8A84C917FBE7B21937FD7AC55947FC78A2D967FCE922C977E9D5411987EB26F1B
9A7FB06C1B9B7EC184269D7FD3AA569F7FCC9534A07FCFA656A17FBC7D21A37FC78E2EA37FC78E2EA67FCEA857A67EC8963DA87FC89437AA7FC89840
AB7FC59136AD7FC59236AD7FC59236AF7EC69A46B17FC49742B27FC29239B37FBF892CB57FBF8D33B67FC29848B87FB98328BA7FC2A25BBB7FC2A55F
BC7FB98933BE7F8C4C0FBF7E7F3D0AC17F894A0FC27FAC7B2DC37FA0681DC57F915614C67F955B16C77F996118C97F945C16CA7FA67526CC7FA36F1F
CD7F9D691ECF7F915B17D07F8A5314D27FA57C32D37FA58039D47FA68441D67FA27F3BD77F92611AD87F93651FDA7F99702ADC7F956D26DD7F916620
DE7F8E631DE07F93702FE17F927336E27E937D48E47E886220E57F8B6F36E77F856327E97F82662EE97F82662EEB7F7C5F29ED7F785F2DEE7F766133
EF7F705421F17F684E1FF27F65522AF47F544320F57F4F3C1AF77F4F3B16F87F4E3A15FA7F4F3C19FB7F504020FC7F513F1CFE7F513C17FF7F513A13
0081CA8F310180D59D3A0381BE7B240480D2942F0580D99F3A0780DBA4410880E0B0530A80E4B75C0C80E0A7400D81E0A53C0E80E5B3521080E5B351
1181C57C201380E8B7571480E4AA401580DD9B2F1780E2B1561980D08E311A80E8B0491B80D7932D1D80E7B14D1E80ECC0651F80E9B44F2180DA952C
2280E09C2D2481DD992E2581CD84232680BF721B2880BF711A2A81AF5D132B80C3771E2C80E7A6352D80EBB1472F80C4781D3080C2751C3280BC6D19
3381C5791D3580CC81213680E19D303880C77B1E3980C77A1E3A80EDBC5D3C80DB942A3E81EDB8513F80EDB8524080DF9A2D4280D68E254381EBB551
4580E19F344580E19F344880E19D304980E5A4374A80EBB54D4B80F1C76C4D80E9AC3F4E80EAB0465080EDBB595280ECB9565281E9B5545481D89127
5680EBB6525781D087225881E3A0325A80CB82215B80D48F2C5D80D792295E80E9B6535F80E8B44F6181E5A83B6280D9952B6480E6AF486580E09E2F
6780E6B04A6881E8B6546A80E2A9426B80E0A33B6C80E1A63F6E80DE9E326F80E3AC477180E1A9427280E8BF677380EAC6737580DFA43C7680D69429
7880DDA1397981DC9E347A81DDA23A7C80DFAA487D80DFA9477F80DEA9478081E0B1548280D799318380D0902B8480D7982E8680E0B9638780D8A345
8981D1912A8A80D599328B81DBAB4E8D80D69D378E81D7A1409080D7A6489180DBB25D9280DCB7659580D19B3E9681D29B389780CE96369980CC902C
9A81D09A3A9C80D09D409D80C78D2E9F80CE9A3DA080C58A2AA181C08123A381B97B22A481CFA44EA680CEA451A780CEA756A981C58C2DAA80C79438
AB81C89940AD80CAA250AE80C38D2FAF80C4933BB180C59843B280C08B2EB381C08B2FB580BF8D33B681BE8C33B880BB872DB981BE913EBB80BD9341
BC80BF9B50BD80B17A24BF809A5E16C080905212C2808C4E11C3809F651AC5809A6018C680A56F1DC7809C6419C980996118CA808A4F12CC80A77523
CD8096611BCF809C6A1FD081976219D1808A5314D380A78949D480A4803BD6819B6B1FD780996D26D8808F5E19DA809E7C3BDB80986F27DD8190641E
DE80936A23E0818E641EE181926E2DE280937A41E4808A6522E5808D743DE6818B6E34E880866931EA8081652FEB8079561CED81785A23EE806F501F
EF80735D2FF1806C582FF280665025F480584724F58052472CF780524527F8814E3916FA804E3913FB80503D1AFC80503A15FD80513F1DFF804E3510
0082CB93380281AD69230382CB8B2B0481DAA23E0582DEAC4C0782E1AF500982DEA53D0A82E3B3530B81E8C16B0C82E3AE4B0E81D798351081E3A83F
1182E6B4531281E2A3361482E4A73B1682E6AD461781E5AA411882EBB9581A82EBB9571B82DB972C1C81E4A3341E81EBBB5D1F82DA93282182E6A536
2282D086232482EEBE5D2582E29F312782BA6B182882BC6D192981B869172B81DC962B2C82DF992A2D82F1C3642F81D086223081BA6A183281B76716
3482C4771C3581D58C253682EFBB563882DD972B3981EBB7553B81EEBA563C82E29E2F3D82CF85223F81EBB34A4082D58C244182E19C304381EBB551
4481D9932B4682BD6E194782E4AE524981E8A8374A81EAB0464B82EDB7514D82F0C3654F82D68F295081E6A3315181D8942E5382CD83215482D68E26
5582C981255782E29D2D5982EBB9565A81ECBC5C5B82ECBA595D82EBBA585E82EBBA585F81E7AE456182E8B34F6282E5A73B6482E3A4366582E09E30
6681DB962A6881E8B6546A82E4AA406A81E1A1336C82DA96296E82E3AA426F82E6B3517182E1A63C7281E2AC487382DC9C307582E5B5567682E1A943
7881CD8B2D7982E0AA457A82E2AE4D7C82E2B1517D81EACE827F82D5962F8182E1B3588282D99B328382D08E288482DBA94D8681DDAD4F8781C38023
8881B56D1A8A82D191298C82D9A3418D82DAAA4D8E81D7A1409082D9AA4E9181D6A1409381D39C3B9482CF912B9582D6A64B9782CF922B9881D09A39
9A82D19C3C9B82D4A64D9C81CF9A3B9E82CD97389F81C88D2CA182C38627A282C08123A382C38626A581D1AD5EA782CB983DA881CCA04AAA82CA9A40
AB81C89940AD81C69740AD82BC842AAF82C18828B182C18A2AB281C29036B482BE8729B581BC862BB682BB8224B782C09038B982C39F53BB82BE9442
BC81BD9444BD82AA701EBE81A16519C081A56B1BC281905212C382A76F1DC582A46C1DC6829C6319C7829C6319C982A97420CA81A46F1FCC82A36F21
CD8281460ECF81AB8338D082966119D181925C17D3819E6E21D481824B11D6819B6B1FD782996B21D981905F19DA81835013DB8190621EDD8190641E
DE82977330DF82936A24E181926E2DE382907133E48190753EE5828C6B2DE782866426E982866E39EA82816228EB827F6128ED827D6839EE81755925
F0826F501CF0826F501CF281664E21F381614A20F5814F3B17F682503E1CF882503D1AFA82503F1EFB82514120FC82503B17FE824D3511FF82523B16
0083C48A330283B26E200283B26E200483D89C350583DEAA490883D99B330883D99B330A83E5B85D0C83E4B4560D83E4B04C0E83E3AB440F83ECC873
1183EABE611283E3A5391483E3A73E1583E6AC431783DE9D331883CF8A2B1A83E8B4541B83DF9A2C1C83E7A93B1E83E8AD432083DF9A2C2183E8AF49
2283DF9D332383EBB44B2583CE84232783B96A172883CF84222983C4771C2B83BA6B182C83D288232E83D8912A2F83C0711A3083B767163283CD8221
3383B05E133483CB7F1F3683EFBB583883E5A63C3983D88F263B83D78F283C83CE83213D83E4A3373F83E4A3394083E7A93F4283C2751D4383CA7E1F
4483CB81234683A8540F4783E4A4394983ECB3494A83E8AB404C83EAAD404D83EEBC584F83E29D2F4F83E29D2F5283CC81205283CC81205483E8AE47
5583E29D2D5783D48C255883EBB54F5A83F0C66C5B83EDBE5E5C83F1CB735E83E9B34D5F83EDC0636183E9B34E6283E8B24C6383E8B24C6583E1A032
6783DC992D6883E6B04A6A83E6AF496B83E5AC446C83E6B6576E83E3AA416F83E3A83E7183E3AC467283DFA43D7483DE9E317483DE9E317683E4B14F
7783DB9B307983DDA1387B83DDA23B7C83DFA9467D83E2B2537F83E1B1538083E5BF698183E1B3568383D899308583E2B8618683DFB2578783DEAF52
8883D79E3A8A83C682228C83C6862A8D83D398338E83D4972F9083D8A3429183DCB35D9383D8A84C9483D297319683D0942F9783D19A3A9983D19936
9A83D19B399B83D6AB559D83C68A2B9E83D2A2479F83C78C2DA183C68B2CA383AC6919A483CC983BA583CEA047A783C3892AA883BB7D21A983C48928
AB83C38B2DAC83C79336AD83C38C2EB083BE8427B183C69945B283B57A22B383C08A2EB583B0751FB683B57B22B883BC872CB983BD8E39BB83BE913C
BC83BE9442BE83B98831BF83BB8F3EC183A56B1BC283AE7C2CC383A46B1BC583AC7723C6839B6118C783A26B1DC883AD7A25CA839C651BCC83935B18
CD83A47121CF83A47325D08399641AD28397631AD383854D12D5838C5715D68395631AD7838D5A17D88398681DDA8394671FDB83916522DD839A7735
DE83956C25E083936B25E183926B26E2838E6621E483885F1BE5838B6523E6838B6B2EE883886C34EA83836731EB8380632BEC83827042EE83785B25
F08372592AF1836C511FF383655128F4835D4419F58354421FF783514222F883503D1AFA834E3813FB83524425FC834F3A16FD834F3C1BFF83564522
0085C0822C0185B370240284AB651D0485DEAB4B0685E3B65A0785E0AC490884E2B1510A85E4B4540B84E8BD630D85E4AE490E85E5B4551085E9BA5C
1184EABB5D1385E7AF471484E5A93D1584ECC0631685DC9C351884E7AD451A85F1CA721B84E4A5391C85ECB9561E84EDB9551F85EFC2632185DD972B
2284F1CA732485EBB44F2585CB81242785C3751C2884C3761C2A84AC5A112B84C5781D2C84E49E2C2E84E8AF4A2F84CD82213185BC6C183285C87C1E
3484D58C243584D084213684DB93273884E7A4333984DB92273A85E6A02D3B84E6A02C3D84E8A5343E84EEB54C4084D88F254184C77B1F4384E6A334
4484B262174684C1731B4884DC972E4885E4A3364A85EAB34D4B84E8A7374D85D890274E84E29D2E5085EAAE445184D58C255384CD83215484D99229
5584D991265785EEBE5D5885F1C86D5A85EDBB5A5B84EFC3675C85E9AF455E85EBB8545F84EAB5506185DD982C6285DF9B2C6485E4A5396584E4A83D
6785E4A73E6884D38D256984E7B04A6A85E6AE466C84EBC3696D85E7B4526F84E4AA417084E0A1347285E4AB447385E5B04C7585E7B95B7784E1A942
7785E6B7597985E3B04F7B84E5B75B7C84E4B5587D85EBD0847F84D5952F8084E1B2538184DDA5418385DFAA488484D6962D8684DCA7448785DCA643
8984D5962E8A85C986238C84BF7A1F8D85D79B338F85D69E3B9085CF93339284DDB7649284DDB7649485DBB35D9584D7A6489784DDBF749884D19833
9A84D29B3A9C85D6AA539C84D5A84F9E84AF6B1AA084D1A146A184CB9231A385B06D1AA384B8781FA685CB973CA684CD9D43A884CB983CA985CC9E47
AB84C38929AC84BE8326AD84C8963BAF84C89942B184C38C2DB385C69B47B484BC8326B584B97F23B685C08B2EB885BF8F39B984C0933FBB84C19A4C
BC85BD8E38BD85B17923BF84BE984BC084BA8D3AC285B5832CC385B78833C585B78C3CC685B17E29C8859A6119C9859F681BCA84AA7622CC85AD7F30
CD84A26E1DCF85AD873ED0849B671FD185A77D33D385864E12D484854D12D684824C11D785996A21D8849B6E23DA84A07E3CDC849E7E3FDD859A732C
DE85987029E084977738E184916820E285916C29E484906F30E5848F7136E7848F7C4BE8848A703AEA84866E3BEB84806128ED857A591EEE847A6130
F08476653BF08476653BF284604012F4845F471CF584574622F784524426F8854C3510F984514020FB85503E1BFC8551401EFD844F3B19FF8455411C
0086BC7E2A0286CD8F2E0386DDAC4E0486DFAE500686DFAA460786DCA23D0986E2AC480A86E7BC610B86E5B4540D86E9BD610E86E6B3501086E6AF48
1186E6AE471385E7AF471486E7B5551586E7B04A1786E7AD441886EAB24B1A86F0C76C1B86D794321D86F3CF781D86F3CF782086D790292186D68D25
2286E09C2F2486EFBD5A2586C3761C2686B868172886D186222986D389232B86C77A1E2C86DA92272D86E19B2D2F85BA6B183186C1731B3186C1731B
3486C6791D3586E6A12F3686DD95283886D186223986E9AD453A86E9A7363B86E29C2D3E86ECB0463E86ECB0464086CF85254186EDB54D4386C5781C
4586DC962C4686E49F2E4786F0BD5A4886EEB8504A86E9A8374C86DD982F4D86E6A83F4F86DA92275086E49F2D5186E7A3305386D7912A5486C3761C
5586CC82215786F0C4675986E8A93A5A86E9AE435B86EBB34A5D86EFC3675E86F0C76D5F86EAB5506086E5A83C6286D48D256485E4A5396686E2A134
6786E5A73A6886E4A6396986DA952A6B86DE9C2F6C86DC992E6D86DE9B2C6F86E6AF4A7186E8BB5F7286E3A83F7386E7B6567586E7B7597686E5B352
7786E7B95C7986E2AB467B86E2AB467C86E4B3547E86E0A9437E86E0A9438086DEA8468186E0AD4B8386E2B65B8586DAA03A8686DDA8458886E1B55B
8986D08F2A8B86B36B198B86B36B198D86CB89268E86D4972F9086DDB1599286DBAF579386D8A4449486DCB5609686D8A94E9786DBB5619886DCB866
9A86DBB96B9C86D29E409C86D29E409E86B978209F86B06D1BA186D9BC72A286CD983BA486B06E1BA586AD6B1AA786C99538A886CEA24CAA86CC9E46
AB86BF8528AC86C69032AE86C79438AF86C38A29B186C79840B286C5953CB386C8A151B586C7A051B686C18F35B886C7A75DB986C49D4DBB86C39F53
BC86BF923FBD86B98328BF86B78229C086BD9547C286BB9142C386AE7924C586B58633C686B3812BC786AB7623C986A7711ECA86A57020CC86AD7C28
CD86A77524CF86A16E20D086AC8337D186A77625D386A37529D486905D1CD686865013D7866F3408D9868F5D19DA86936521DB869F7A36DC869B7128
DE869F8449E0869A7D40E186977636E28696793FE486906C2BE6868C6A2BE7868B6B2DE986856225EA867D5921EB86856B37EC86806530EE867A5D27
EF866D4916F1856E5324F286654513F386674E1FF5865D4E2AF7864E3914F8864E3A16F986472F0EFA86514121FC86513E1BFE86523D18FF8655421E
0088C3862D0187D1993B0387D9A03B0488E0AF510687D699370787E1AD4B0988E3AE4A0A87E3AD480C88E6B3500D88E6B04B0E88EECB771088ECC267
1187EABA591287C57C201487E6AA411587AD5D141787EAB34C1988E6A6371987E7A83A1B87CF892A1D87EBB34A1E88CE84241F87D7922C2187CB8021
2387EDB44B2487ECB2482587CA7F212687D58C262787C97D1F2A87D388232B88D48A242C87D990262E87CC80212F87BF701A3087B361143288C0711A
3487BC6C183587E6A12E3687E19A2A3787D98F253988E097293A87DB93293B87EEB7513E88EAA7343F88F3C3614088F1BD584288B361144387B96816
4488D8912D4687ECB34B4887F0BE5C4987EFB8504A88EDB54C4C88EAAE454D87E6A3324E88EAA9374F87E29D2F5287E7AA425387D389245487E19A2A
5587E7A7395787F1C4665988ECB54D5A87EBB34B5B87ECB7525C87EEBF5E5E87EDBD5C6088E8AC416187E09B2C6287E2A0326487D893296688E8AF46
6788EBBA596887E5AB426987D18A256B87E6AB426C88E6AB406E87E1A1326F87E5AA417088E09E307288E5AE487388D5922B7587E4AB447788DA982D
7788DA982D7988E4B04D7B87E2AB457C88E3AE4B7D87E5B95D7E87E0AA468087E3B4568287E4B95F8387E0AD4B8487E0AE4E8688E2B55A8887DEAA49
8987D79B368A88D594298C87BA731C8D87CD8B278F87D498329087D498329288DEB6619387DAAC519488D9A7489687D8A84B9788D59E3B9987D49D3B
9988CF902A9B87C6892C9D87D5A8509E88CE96379F88B5721DA187D5AD59A288D09E42A487C89237A588D0A046A787B67620A887CEA24BAA87CB983B
AB88CA973AAC88CCA04AAE87CFAC5FAF88C7973FB187C59134B387CCAA60B487CAA75BB588C69944B687B98128B788B77C22B987C8AB65BB87C39E52
BC87B98225BD87BE9241BF87B8852DC087BA8A33C287BC9344C387B6832AC487B88D3CC687AF7A25C887B07C25C988AB7723CA87A8721FCC87AD7B25
CD88A97623CE87AC7E2ED087AB8134D287A67524D388AB8740D487A47D39D6888D5919D7878A5514D88779410DDA88A18040DB87A17F3DDD879D7834
DE879A742EE088956A21E187987839E287977A3DE487895F1CE687886120E7878D6F35E9888B723DEA87866930EB88897749EC887C581EEE877C622E
EF88785B27F1875F3B10F3876D5C35F487695C3AF5875D4921F7874D3815F8884F3C17F9874F3B16FB8853482CFC87503C17FD87503B18FF8856431F
0089C3862D0288DBAC520389D99D350489E1B4580689E5BC640788E5B95E0989E5B3520A89E1A43A0B89DB9B340D89E3AA420E89EABC5E1089E9B754
1188EEC76F1289D089251489E5A73B1589D189261789E8AF481889E9B0471A88EAAE431B88DA942B1C88E09E321E88CE84241F89C77A1E2088E2A53F
2289E6A12D2388EFBB562589E7A5352789EAAB3C2888D990282988E09A2F2B89E39C2A2C89CA7E1F2E89E6A3342F89AD5A113188BD6D183289B86716
3389D68C263588C97C1E3689D388233889DE95283989EBAB3E3B89E6A2333C89E39B2A3D88ECAD3E3F89F5CA6C4089E7A12F4188D48A234389B46214
4489E5A9444689EBB1494789F3C5654989E1992A4A88EDB54C4C89E49D2B4D89E49F2F4F89EEB74E4F89EEB74E5189D288235288C5791E5489EAAD42
5688EDB8515789F1C5675889F3CB715A89EDBB585B89EFBF5D5C89EDB9545E89DA93275F89E7A6366089E9AC416289EAB5506489E7A93D6589EBB651
6788EBBA596889E5A63A6A89D089266B89E2A43A6C89E4A5376E89E5A83C6F89D28B257089E09F327289E4A83E7389E3A73D7589E5B04B7789E1A336
7889E4AE497989E0A2387A89DFA2387C89E2A9427D89E2AA447F89E4B6588189E4B5588289DEA43B8389E5BB628589CC8D2F8688E2B55A8788E2B85E
8988CF8F2C8A89B066178C89A053108D89BF791E8E89C582259089D89E399189D2952F9388D7A13E9488D9A7489688DAAD539789DEBB6B9989D29936
9A88D5A2449C89D39C3A9D89D6A94F9E89C889279F89D09A3AA189CD9330A289CF993BA489CE9A3BA588D0A046A789D2AA56A889C9963CAA89AD6B1A
AB89AD6F23AC89B97B22AE89CDA552AF89C48B2CB189C99C47B289C59339B489C6963EB589C8A04FB789BA8026B889C19038B989C59C4BBA89C39948
BC89C39D4FBE89C1994ABF89C19B4EC088B8862FC289BA8D39C389B88934C588B99143C689B07A23C789B38029C989B2802ACA889E661BCB89B07E29
CD89AE7F2DCF89AA7825D088AA7D2ED288AD8A43D389AA8135D589A77D31D689A78138D789A07225D98994621BDA89A48240DC899F7A34DC899F7A34
DE88996F25DF89956921E1889A7E43E289977737E489926F2DE5898F6926E7898D6D2FE9898C743EE9888B723DEB89876F3BEC89816024EE89663E0F
F089745219F189725520F3896D582CF489675024F588604C25F689553F18F8894F3A14FA8953482CFA8953482CFC89513E1AFD88513D18FF8956431E
008AC1832C028ADDAB4B038ADCA541048AE3B960068AE7C06B078AE5B85C098AE0A53C0A8AE3AB450C8AEAC36F0D8BE3A63C0F8AE8B24D108AECC064
118BE5A73B138AE6AA40148AE9AF46158AEAB450178ADD9D37188BEBB44C1A8AEBB34A1B8AE0A5441C8BCC81231E8AD187231F8AB96917208AE29F33
228AE9AB3F248ADE982F258AE19A2A268AE8A83B288BE9AA3C298AE59F2E2B8AEAA8382C8BE9AA3F2D8AEFB4492F8AC5761C308AC6781C328ACE8120
348BE8A83D358ACD8020368BD58B24388ADE9528398AF3C3633B8AE29C2F3C8ADD94283E8AE39E303F8ACD8428408ABF6F19428AC87A1D438AD38824
448BEAB352468BEEB245478BDD972D498AE8A4334A8AECAF444C8AF1BD584D8AEBAA384E8BEBAD40508BEEBE60518ACA7E1F538AE9AA3D548AF4CB70
558BF2C363578AEDB44B588AF7D9885A8AE9A8385B8BD58C255C8ADB93275E8AE4A2335F8ADF9A2E618AE5A536628BE9AE44648AE7A739668AE8AC40
668AE8AC40688BEAB5516A8AE3A2336A8AE3A2336C8AE5A83D6D8AD08A276F8AE5AE49708AE1A742728AE4A73B748AE8B654748BE5AC43778AE3AC48
788AE2A63B798AE2A9427A8ADD9D337C8AE3AE4A7E8AE4B4557F8AE2AD4A808AE2AF4D828AE6BC63838AE0AC4D848AD18E27868ABB731D878AD79529
898ACF8B258A8ABC751D8C8BA255108D8AC27C1F8E8ACC8A278F8AA95F15918AD2942E938AD4A045948BC07C22968AD9A748978AD59D3B988AD7A74A
9A8AD8A94E9C8AD5A2449D8ADDBE729E8ADAB766A08AC38629A18AC48729A38ACC9536A48AD4AB56A58AD2A54DA78AD5B263A88AD2AA57A98ACA973D
AB8AB97A21AD8A8C430BAE8AA8671DAF8AC38A2CB18AC48F33B28BC38928B48BBC8124B58AC5943AB78BC18B2EB88AB97F24B98AC6A153BA8AC08E35
BC8AC6A55BBD8AC29B4CBF8ABD8F39C08AC2A057C18ABD9240C48ABB9243C48ABB9243C68AB98F40C78ABA954AC98AB2812BCA8AB2822ECB8AB58E42
CD8AA87523CE8BB08638D08AAD8131D18AAA7C2AD38AA5782CD48AB09659D68AA88138D78AA7843ED98B9A691DDA8AA17930DC8AA48A4EDD8AA28649
DF8A96691FDF8A96691FE18B98732FE38A96783CE48A947537E68A906F30E78A90763EE88A896B35E98A85642BEB8A85652AEC8A7E5819EE8A7A581E
EF8A7B5D26F18A745825F28A715726F48B6A5529F58A634E26F78A503C18F78A503C18F98B503D1AFB8A51401EFC8A503A14FE8A54421EFF8A554019
008BB67627028BDEAE51038CDBA039058BE5BD66068BE3B354088BE3AC47088CE3AE4A0A8BE4AF4B0B8BD9972E0D8BE3A63C0E8BEDC56C108CEAB95A
118CE6AC44128BD48E28148BEAB24A168BF2CC75178BF1C96F188CEDB8531A8CEDB9541B8BC87C1F1D8CE29D2E1E8CC0721B1F8CBC6C19218BE9A838
228CEEB854248CCF8422258CEBAB3C268BE19B2C288CEEB346298BDD95292B8CE9A6362C8CEBA9362E8BDA91282F8BBB6A17308CD58923318CE1992B
338CDA9027358BD18522368BD58B24388BE19B31398CF3C05C3A8BF6CC6F3C8CDF982D3D8BEEB0423F8BEDB042408CE4A033418CD68B24438BDA9026
458BEEB245468CF2C05B478CDF9A30498CE49E2F4A8CEEB0424C8BEDB0424D8CF2BE5A4E8CEAAA3B508CEFBA55518CF2C15F538BF4C96C548CE9A738
568CE8A534578CE9A633588CE8A7365A8BE8A83A5B8CE8A7365C8CE5A1315E8CECB34A5F8CEFBE5D618CECB64E628CE5A231648BE8AB3F658CE5A230
668CEDBC5B688CE6A7396A8CE5A4356B8CBE711A6C8BCB81206E8BBB6E196F8BAB5B12708CE3A436728CE5A93E738CE6AE46758CE8B553768CE6B14C
788CE5AE47798BDDA0397A8CE3A83F7C8CE4AD487D8CE4B04D7F8BE5B557808CE1A841828CE1AC49838CE5B95E848CE2B04F868CD4942E888CBC741C
898BA153108A8CB167178C8CA85C138D8CC681218F8CAC6115908BC17C1F918CAC6215928CAE6517948CB06818968CC37F21978CC37F21988CAB6216
9A8CB26C199B8CD199399D8BD9B05A9E8CD19731A08BD3A143A18BBF7F24A38CCD9639A48CD2A246A58BD2A64EA78CD1A44CA88CCE9A3CAA8CCB9739
AB8BD0A753AC8BC48928AE8CC78F2FB08BC6933BB18CCB9F49B28CC38A2BB48CC49137B58CC9A04DB78BC18B2EB78BC18B2EB98CC18F36BB8CC09039
BC8CB9832ABD8BC19745BF8BC09543C18CBD913DC28BBE974AC38CB9872FC58BB98F3FC68CBE9E57C78BBA964BC98BBCA260CA8BB79147CC8CB18330
CD8CB6944ECF8BAE8231D08CAF873BD18CB29451D38CAC8337D48BAD8D49D68CA8813AD78CA4792ED88BA07326DA8BA07830DB8CA0772CDC8C996E28
DE8B9A6F26DF8B996F26E18B98732FE38B97783BE48C94712FE58B94763AE68B927439E88C835919EA8C7C5318EB8C84632AED8B714913EE8C7D5E25
EF8B79591FF18C765B27F28B735C2EF48C6C5930F58C63491BF68B5A451CF88B514120F98C514121FA8C503F1EFC8C513E1AFE8B533E18FF8C543D15
008DCB8F31018DC7892E038DDCA23B048DE0AD4C068DE6BC62078DE4B150098DDEA33D0A8DE3A83F0C8DDD9D340D8DDD9D350E8DBE731D108DE0A034
118DDB972F138DE4A439148DF0C56A158DE9AD41178DEDBB5A188DEBAF431A8DE9AA3D1B8DDA92271C8DAE5C131E8DA14C0C1F8DB26114208DE7A63A
228DE29C2E238DDB9C3F258DEDB349268DF0B850288DDF992E298DD78D262B8DE19A2C2C8DEDB0422D8DDC93282F8DB96716308DE7A53A328DDC9227
338DD78C24358DEBA733368DEDAD3D378DF4C15D398DF2BB523A8DF1B74C3C8DF1BA533D8DC174203F8DEFB54B408DDF972C418DC1711A438DCD8021
458DF7CE72468DE59E2E478DEDAE3F498DEAA5324A8DF7CF754B8DF8D2794D8DEEB3464F8DE59F2C508DF3C463518DF3C260538DEDAF41548DEEB54C
558DF0BC57578DE49F2F598DEAAC3F5A8DE7A4345B8DE6A3345C8DEEB9535E8DECB2475F8DEFBD5A618DE4A02F628DEBB147638DE7A331658DE9AD41
668DEAB148688DE09B2B6A8DDE9B306A8DDE9B306D8DB364156E8DA5530F6F8DD18924708DE9B451728DD7922A738DE5AA41758DEABB5C768DE8B654
788DE2A438798DD792287A8DE6B3527C8DE8BB5E7D8DE6B4537F8DE6B85B808DDE9D2F828DDEA239838DE4B456848DDD9E32868DD4932E878DA85A12
898DCA85238A8DB369188C8DCC89268D8DD4932A8F8DBB741D908DD29737918DC78525938DA65C13948DA55A13968DCD8C27978DAF6718988DB56F1B
9A8DBC781E9B8DC584239D8DD9AF589E8DD8AC549F8DC98C2CA18DBC7C24A38DC38323A48DAE6919A58DB77621A78DD5AF5DA88DCE9C3FAA8DCD9C42
AB8DCC983BAD8DC88F2EAE8DC88F2DAF8DCA9B43B08DAE6E1BB28DBC8023B38DC69741B58DBE8529B68DC6973FB88DC3933CB98DC59A46BB8DC39641
BC8DC08C32BD8DC29743BF8DC19644C08DBE8F38C28DBF9647C38DBC8E3AC48DBB8E3CC68DBB9243C78DBB9549C98DB58735CA8DB9964CCC8DAF7D2A
CD8DB38A3DCF8DAE7F2BD08DAC7D2BD18DB49959D38DAD853AD48D8B5313D68D9A661BD78D8B5514D98D9D6D1FDA8DA17529DC8D9F762CDD8DA17E3A
DE8D9E7A34DF8D9B7633E18D7B4A15E28D875919E48D997F46E68D724313E78D744410E88D865C1AE98D835B1CEB8D825B1CED8D7E5B1FEE8D81652E
F08D7A5F2AF18D775B26F38D705727F38D705727F58D644A1CF78D513B15F88D4C3714F98D513F1CFB8D534729FC8D503B16FE8D554422FF8D543E16
008ECE9232018ED49935038FD89A32048EDEAB4B058EE4B558078EE2AC47098FE7B8590A8FE5AC440B8ECD89290D8EE1A0330E8ED58F28108ECC8423
118EE5AC48138EDE992B148FE9B04A158EE29F33178FECBA59188EE5A73C1A8EEAB24B1B8FE09A2D1D8FC77A1E1E8FAD5A121F8ECC8021218ECC8022
228ED68D28238FE29B2D258EDC9227268FBD6D18288EE39C2C298FCC7F1F2B8FDE95292C8FCF82212E8ECA7C1E2F8EC06F19308FD38722328EE1992A
338EE0972A358FE49F32368EE39E31388EF3BF5A398FF5C4613A8EF8D1763C8EF7CB6C3E8FF3BD563F8FE9A536408ECE8120418FD78C24438EB66415
458EF0B548458FF5C564478FEEAF3F498FF1B84F4A8EFAD9854C8EF0B64C4D8FEFB3464E8FEDAC3A4F8EEDB246518EF2BE5A538FF6CC6F548EF1BF5A
558EF0BC56578EF1BE5A588EEDB2475A8FEBAC3C5B8EE9A8375D8FEEB7505E8FE8A7385F8EECB349618FEFBE5B628EECB44C648EEFBF5D658EECB54E
668FE29E2F688FEAB045698FE7A7386B8EB668176D8FC3771C6E8FC2761C6F8EE5AC45708EDA9428728EE19D2E748EE7AE46758EE6AD44778FEBC065
788EE6AF49798EE5AE477A8FE09F327C8FECC56F7D8FECC7717F8EDA982E808EDD9F34828EE0A53D838FE8C16A858ED6932A858FE1A943888FA55711
898FA456118A8EB66D198C8ED593298D8ED391278E8ED39128908FBF791E918EDAA03B938FBC761D948ED19128968ED49730978EC38125988FB6701D
9A8EAD66179C8FB9751D9D8FCF94319E8EDAB35FA08FD9B25EA18FD09836A38EB26F1CA48EBB7B22A58EA35C14A78ED09F44A88FC68A2AAA8EC4882A
AB8EBD7F24AC8ECD9F47AE8ECC9B41AF8FCB983CB18EAB6B1CB28EBB8129B38FC59238B58FCFB169B68ECAA251B88FC5953CB98EC69A46BB8FC18E34
BC8FC08D32BD8FC08F37BF8FB67E26C08FB88025C18EBA862DC38EBF9A4DC58FBE974AC68FBD9649C78EBA9041C98FB5842DCA8EB89245CC8EB58C3E
CE8EAE7D28CF8FB2883AD08EB0893ED18EB59958D38EA97C2ED48F9D691CD68EA37325D78E8C5615D88E99671CDA8EA2792FDB8EA47F39DC8EA17D38
DE8F875516E08E895816E18F7D4B12E28F895917E48E936B27E58E805319E68F8D6421E88E845C20EA8F835B1AEB8E825C1EED8E846934EE8E826731
EF8E785720F18E7A6334F28F755B29F38F6F511DF58E675025F78E533F19F88E4B3512F98E524425FB8F524221FC8E4C3410FE8E564828FF8F55411B
0090C4852D0190C88C310290E1B65E048FDEA6410590E2B0520790E8BF650990E6B6580A90E2A4370B90E3A73C0D90DD992C0F8FDC982D0F90CA8123
1190DD9A30138FD992281490E6A6371590DC972C1790D48B251890D88F261A90E5A02E1B8FE09A2D1C90E29D2D1E90AC59112090E8A83C2190DA9126
2290D68C252490CE82222590E39C2C2790B25F132890DA8F262990C97B1E2B90C97B1E2C90C6771C2E8FD68B242F90D68B243090D083213290E29929
3390D88D253490EDAD3E3690ECAD403890F4C15C3990F8CE713A90F2BB533C90F5C35F3D90F0B74D3F90CC83294090C2711A4290AF5B114390F3BE57
4490F4C25D4690E7A5394790EEAD3C4990F4C35F4A90F9D47C4C90F0B4474D90EFB3464E90F3C05B5090F6CC705290EEB0415290EEB0415490F3C462
5590EFB64C5790F0BA525890EEB64F5A90EFB74F5B90D58B255D90E39D2E5E90EEB64D5F90EEB74F6190EFBB566290E6A73C6390EBAF426590E7AA41
6690ECB44B6890EAB7566990B96D1E6B90B363156C90CC82216D90C0731B6F90D890267090B86A187290CC84237390DB99327590E9B44F7690E7B049
7890E5AB417990E4AB447A90DD9B2E7C90E4AB437D90ECC56E7F90E5B14E8090E2A9408190E5B2508390E3B04F8490DA992F8690B86D198790B36817
8990D3912C8A90CB85238C90A0520F8D90AC60158E90AC611590909E500E9190B46B199290BD761D948FCD8B269690C17D219790C17D219990CF922E
9990CF922E9B90A961159D90BB771E9E90C98926A090CF9533A190D6A84DA390CA8E2CA48FBA7820A690BA7A23A790B06C1AA890BD7D20AA90B06D1A
AB90C08123AC90C68928AD90CD9C42AF90C8902EB090C48928B290C79337B490BF862BB58FCFB169B690CBA656B790C79942B990CAA75ABB8FC18E34
BC90C39641BD90C2933DBF90BD8729C090BC882DC290BC8A32C38FC2A35CC590BF9B4FC690B7832AC790B88730C990BB964BCB90B2802ACC90B58B3B
CD90B38939CE90B89954D090B4934DD190B28D44D390884D11D490935C17D690A37325D790A9823AD990A88846DA90A07123DC90A27B34DD8F9F772F
DE909F7932E0908F5F19E1906D360AE290804E13E4908E621CE590977A3EE78F947A42E890917339EA90896322EB90845F20ED90866B35EE907F5C20
EF9080642DF1907A612FF290786234F38F6F511DF5906B5B35F790533B14F890452D0EF9904D3713FB90503C18FC90503B17FE90543F19FF90553F18
0091C0802B0291DDB0570391DCA33F0492E0A9450591E1AF510791E4AE4A0991E6B4520A92E3A83F0C92E5A83C0D92E6AC420E91CC86291092EBB856
1192D088271391C67B201491E19F341592E29F311791B96A181891CB81241991E09A2D1B92D489241D91C77A1E1E91BC6D191F91DD94282192E49E2D
2391EDAE3E2492E4A0332591B664152691A34C0C2892A44E0C2991BD6C182B91BF6F192C91AF5B112E92D589232F91CD7F1F3092D98E253291C8791D
3391C8791D3592EEB3493691F3BE563892F3BA4F3991F0B2433B91F4BE563C91EDAA373D92F1B6493F91E29B2F4091DE962C4191C06F194392F8CD70
4491F4C4634691EBA9384791EEAD3C4991F5C96C4A91EEB2474B91F1BA534D92F2BA514E91EBA9385091F4C25F5191F7CD715292F6CC6E5491F5C96B
5692DA91285791ECAB3A5992EBA8355A91EDB1445B92EDB0435D91E6A3325E91EBAA395F91EEB74F6192EEB64E6391DB93276491ECBA5B6591E8A738
6791E5A63B6891C1741C6991BB6C186B92BA6B186C92E5A73C6E91AA58116F91AC5A117192A6530F7291C4791D7392C1751D7591E8B0497692E9B34E
7892E3A4367991E4A73C7A91D7942F7C91E8B6547E91E7B4527F91E1A53C8092E1A73F8191E2AB468391DA99308591CB85238691C2791E8791BC721B
8991DC9F368A91D593298B91AD61158D92A0520F8F91BD761D9091AF65179191B76E1A9391A0531094919F520F9691C683259792D59F409992CD9031
9A92CB8F329B91A45A139D91B46E1A9E92AE67189F91BC781EA191CB8F2DA291D5A345A492CF922DA591C07F22A691D19D3EA891AA6517A991C48624
AB91A45F15AC91B16F1BAD91B6761FB092CA9A42B192A05D17B291CDA14CB392C2882BB591C7953AB692C69337B891C5953CB991C9A150BB91C8A152
BC91C3953FBD92C69E4DBF91BE8A2FC091C5A359C291C09645C491BE9646C491BE9646C692BE9749C791B98934C891B98E3DCA91B5842DCC91AF7B25
CE92B69249CF91B18331D092B08332D191AE7F2DD392986119D4929C661AD691A57627D791A67A2DD991A67E33DA91A27526DB92A68441DD919F7C3B
DE91A07B36E092996E27E192936926E2918A5A18E49195702CE591895C1BE792815316E892907135EA91896526EB92896627EC91805E27EE92836329
F0927F6532F1917C6636F291786233F391725826F591664B1BF79157421AF891482F0EF99141260AFA92513E1BFC91513F1EFD914E3711FF9255401A
0093BF7F2B0193BA79290393DDA7450493E1AE4C0693E6B7590793E5B2500993DE9E330A92E3A83F0C93E5A93E0C92E5A83C0E93ECBB5A1093EBB54F
1193E5A5391393AB59121493A754101693ECB2481793D189271892D188251A93F0BA541B92D489241C93D58B261D93E4A33B1F93C1721B2192E49E2D
2293C1721A2493EEAF402593C678202693C4751B2893ECAE432993E9A4332B929E46092C92A6500D2E93D285212F93E59D2C3093D387243293D38622
3393D082203492E096283693F2B5483893E9A5373992F3BA503A93EBA7373C93F1B5473E92F2B74A3F93E39A2B4092E0972A4193E19D354392F8CD70
4593F0B0404593F0B0404793F2BA4F4892E39A2A4A92EBAB3D4B93F0B1424D93E8A5364E93F8CE714F93EEAE3D5193ECA9385393E8A4345493ECAC3D
5592C5771C5793DE98305992EBA8355993CE83245B93F0B9515D93F3C3625E93F1BD585F93F0BC566193EBAA3A6293ECB2496492EBAF426593ECB44C
6793B463156893A14C0C6A92B565156B92BA6B186C93B869176D93C77B1E6F93E5A4357192A6530F7293B869177493A3510E7492DA98327693D18A26
7793DA98317993E7AE467A93E7B24E7C93AC5C127D93A4530F7F93BD721B8093C67D1F8293AA5B128393C57D218492E0A7418692C67E208792BB711B
8992C882228A93C57E218C93C0791E8D93B065168F93CB87239093AC60159293B46B199292AC61159492B56C199693CD8B259792D59F409893DFB660
9A93CE92349B93D29A3B9D93B7721C9E93AD6617A093A65D14A193CC9336A393DBB96AA393DBB96AA593D5A549A793CA8E2BA893D4A74EAA93BB7A1F
AB93AD6919AC92A86417AE93CFA24AAF93C68A29B193B77820B292C8973EB493C89437B593CFAB5EB693C58E2EB893C89C46B993C79840BA93C89D4A
BC93C49741BE93C59D4DBF93BF8D35C093C6A459C293C3A054C393BF9441C493C19B4FC692BE9749C793BA8C38C992B78631CA93B99142CC93B58836
CD92B58B3CCF93B28635D093B08230D293A0691CD393A97828D4939B651AD593A16F21D793AA8338D893A37120DA939E6E20DC93A37C32DD93A3803B
DE939B6E23E09396681EE1939C752EE293966B21E4939B8148E693926B27E793927134E893927335E993917339EB9382591AEC93866222EE9384662E
F0927F6532F0937F6531F29379602EF493715B2EF5936A5327F692645027F793553A11F9933E2308FB924F3A16FC9352411EFD93544320FF93543E17
0095D094340294D9A2420294D9A2420494E3B3550694E0A63D0795DD9F370994D28F2D0A95E4A73A0B94E7AF480D94E9B34D0E94EFC66B0F94E4A130
1194E8B4531294CB81221494AB59121594B767181794ECB54E1994E7A4361A94E09B311B94F2C15D1C94F2C15E1E94BB6A181F95DA91262194E0982B
2294E4A1362494E097282594F1BB542695F5C4612894F3BE572A94EEAB382B94EEA9342C94EBA6312D94B561142F94EFAF3E3094E9A5353294E59D2B
3395D285213594DD942A3695D184223894E69D2B3994C6761C3A94E59E313C94E2992B3D94F3BB503F95F4BD544094E9A6384195F2B74A4394F3BD55
4494FAD3784694EDAA364794E9A32F4994F1B5474A95F1B64C4B94F4C15D4D94F2B84D4F94F0B2435094F0B4465194F2BB515294F3C05A5494E9A533
5594EEB54D5794E49D2C5894F1BB545A95F6CA6D5B94E9A7375D94F2C15E5E94F1BC566094F4CA6E6194F1BE5B6394EBAD416494ECAF426594EDB349
6794D085226894AA56106994D287236B94D187236C94D68D256D94BE701A6F94CC82217194D089277294D998367394B262147594B769177794BA6D19
7894CA81207994D58F297A94C77E207C95CA82217E94AD5E137E94AD5E138094A554108194A4540F8394AB5D138494C37B1F8694B468178894C47C1F
8994D28D268A94AD61158B94AF63158D94A0520F8F94B76E1A9094CD89249194C27C1F9394D395339494B36A189695C37F249794CC8A269995DDAE52
9A94DCB1599C94C07C209D94C37F219F94A55C149F94A55C14A194BD7A1FA294D6A549A494D39E3EA594D29C3BA794D19B3BA894CE9634A994BC7B20
AB94B9781FAC94AA6619AE94CC9737AF94C48829B094C9912FB294AF6F1EB394CB9D45B594C89539B695C79235B795C58D2DB994CCA95CBA94C39035
BC94C8A254BE95C59C4ABF94C59F51C094C39A48C194C29948C394BF9441C594C19C50C694C4AA68C895BA8C39C994BB9447CA94AE7924CC94B4812A
CD94B78F41CF94B38838D094B0812ED194965D18D3949B651AD595AC8133D694AA7E30D794A16F20D89498641ADA949A6920DB949D6D1FDD94A1762A
DE94A07B35DF9498691FE194A08344E2959A6F25E49493671FE694916923E794937232E894927235EA948C6929EB948C6E33ED94754C15EE957C551A
EF95836934F19475541EF294795F2DF4946F5523F5946A4E1DF7944B2E0CF89441270AF994402509FA944F3E1EFC9552401CFD94523B14FF944F3610
0096DAA4410195CF94370396E2B4580495E3B55A0695DA9A310795DD9F370896DFA1360A95E4A73A0B96E4A5390D96EBBC5E0E96EFC3661096E8AA3C
1196E0A3401395BC6E1A1496DB942A1596DF992B1795E3A5401996C77B211A95E9AA3F1B96F3C3611D95E5A8441E95BC6C192096D084212196D38723
2296DB91272396EEB2482596D288272695F5C4612896F7C9682996F6C6622A96F9CD6F2C96F2B74A2E95C6761C2F95E7A4393095D78A233195D38622
3395D285213596CB7B1D3695D184223795D386223995D78B233B96D68A233C95E1992C3D96F0AF3D3F96EDA6304096EDA9344296F9CC6D4395F4BD54
4495F4BB514696EFB0414795E69D2B4995F0B03F4A96E8A2314C96EBA5324C95E79E2B4E96EDA8345095F4C15C5195F5C4615396EFB03F5495EEAD3C
5696EDAB385795EEB0405896F4C25F5996F2BB535B96EDAD3E5D95F5C96A5E96F2C05D6096EFB4496196EAA8366296EFB8506396E29C2E6595F1C261
6696D88F256895B868176A96BC6D186B95C77A1E6C96CC81216E96E09A2C6F95D48B257095E5A73D7296EDBD5C7396E09D307596DC982E7695BC6F19
7796A4520E7996CE86247B96CE88277C95CA82217E96DB982E7F96E5B04F8196DB982D8195C981218396D48F278495AD60148695B76C198795DA9A2F
8895DEA2398A96A658118C96AF62158D96DA9A308F95BA711B9095C680219296BE771D9295B46B199495B168189595C37D209796D2912A9995DDAE52
9A96D8A03B9B96CE8E2B9D95B068189E96A85F14A096AF6818A196AB6316A296A75E14A495D8AD56A595D5A54AA796C48425A895D19A38A996C48627
AB95C08124AD96B87822AD95B3711DAF96D0A24AB095CD9C41B295B27423B495CDA14CB495CDA14CB695C79235B896CDA95AB995C79942BB96C79B47
BC95C39036BD96C4953DBE95C59C4AC196C49E4FC295C7A963C396C4A257C496C09746C696C5AC6BC795BC913FC996BC9344CA95B48027CC95B88F40
CD95BC9F5CCF96AA7829D096B38C41D1969B6219D3958F5614D495945C17D696AC8134D795A6782AD995AA853DDA9694611BDC96A07022DD96A48039
DE95A17B34E0969E752BE1959C752EE3959A7631E49699732FE595977433E695967433E9958C641FE9968E6825EB958F7843ED96836024EE96764E17
EF9681642EF1967E6634F295785D2AF495705625F5966B562EF695583911F896442A0BF996482F0EFB954F3B18FC9653401CFE95564522FF9655411B
0097DBA4410297DAA23C0397DDA5400497DFA9440597E5B75A0797DB9A320997E1A43C0A97E3A4370B97E6AA3F0C97E7B2500E97EBB6521097EBB34A
1197CD84241297CE84231497DB942A1597DA942C1797E1A0391897F3C4651A97E5A2351B97ECAD3E1D97F1BB531E97EBA9391F97CC80232197D58924
2297CC7F1F2497E49D2E2597DD94282797F2BB542897F5C25C2997EFAE3D2B97F6C5602C97F4BB502E97EDAF442F97B966153097E1972A3297E59C2B
3397C9791D3597E59C2B3697C7771C3897DD92283997E9A12E3A97E0972B3C97F1B03D3D97ECAB3C3F97F4BB4F4097F0B2434197F8C8664397F9CD6E
4497EFAE3F4697F3BA4E4797F6C25C4997F4BB504A97F1B4484B97E49B2A4D97F0B2414E97F3BA4F5097F0B2425197F1B6485297EDAB395497E49C2C
5597F3BD555797F4C15C5897E49F315A97F5C7665B97F0B5495C97F0B64C5E97F3C3616097EDAF406197EBAD416397EAAB3E6497E8A5336597ECAC3C
6797BD6E196897B15F136997C6791D6B97DD972C6C97E9AC416D97E8A93A6F97E9AB3D7097E8A7377297EFC1627397E8AB407597E8AD427697E4A233
7797E5A3327997E8B24D7A97DD992D7C97D28B257E97D8942B7F97E5AB428097E5AC448197E4AB428397E2A63D8497E2A9438697E1A73F8797D79328
8997BB701A8B97A95C138C97C37E248D97E4B5588F97DFA6409097DB9D359197D18F289397D18E279497BC751C9697B8711B9797BB751E9897D0912D
9A97CD8C289B97DBA94B9D97C685289E97AE6517A097A96015A197A96115A397C98B2BA497D9AD55A597D5A447A797CB8E2BA897CA9236A997B7741D
AB97C58624AC97C38627AE97CA8F2EAF97CE9D42B197CEA049B297BD7F23B397A15C14B597B3731DB697BC7F22B897BD8225BA97C59135BB97C18B2F
BC97C08A2EBD97C9A557BF97C18E34C197C49E4FC197C49E4FC497C09543C597BD8E38C697BD8E39C797BE9443C997B8862ECB97BEA05BCC97BD9F5A
CD97B68937CE97BB9C56D097B38635D197A56F1ED397986018D497A06C20D597B08B42D797A3701FD997A67A2DDA97A88139DC97A4792CDD97A37C33
DE97A17931E0979D7125E197976B22E297976A20E4979B7937E697997D41E797957333E8978F651FEA978A621FEB97886324EC97896728EE97846832
EF97856E3CF1977F6633F2977B622FF397755A26F597512D0CF697604316F89749310FF9974E3814FB97513E1AFC97544322FE97523A12FF97503711
0099DDAD4F0299D89F3B0398DDA7430498DFAB4B0598E9C36E0798E3AA410898E4A9400A98E8B14B0C98D28D2B0D99C378200F99C87D211098D89430
1199BB6D1B1399D188241499C0731C1698CC81211799CF87281898F3CD781A99ECAB391B99E7A3331C98E59E2D1E99DC92281F99CD7F202099CE8120
2298D48A262498DE94282598DB90262699E59C2B2799D88E272998EEAE3F2B98F5C0592C98F2B4442E98F6C35D2F99E29D353099A54D0C3198D68923
3398DA8F253498D385213698C5751B3898EFA9343998E3992A3A99D588223C99DE942B3E98DD92263F98F3B74A4098F5BE544299EEA9344398EFAC38
4499F4BB504699F8C9664899E8A2314899E8A2314A98E096294B98D689234D99F0AD3A4F99F4BE564F99F4BE565298E8A02D5398E39C2F5498F4C05B
5698F8CE715799EFB0405899EEAC3A5A98F4C3605B98EEAF3F5C98F3BF5A5E98F7CD716099EEB0416198DE99326298EAA93A6498E6A2326599D8902A
6699CC7F1F6899C6791D6998B969176B98D48A236C99D389236E98E6A4356F98D790277098DD982D7299D78F267498CB81207598E6A4327699C57A1E
7898E3A2347999CC82217A98E5A6397C99B162157D98B86B187F99B96C188099C57B1E8198E5B1518398E1A2368599A555108698D8952C8798C88021
8998BF761D8A99B569188C99DA9E3B8D98E6BB618E99D28F299099D2922F9199D2932F9298BE771D9499CA85239598C37E219799C884239898DAA039
9A98D496309C99D8A03C9D99DEB7649F98B36C19A098A96015A199A55B13A398CA8925A498D6A345A599D09632A698D4A142A898B26E1BA998BB791F
AB98C07F22AD98C78825AE99C78A27AF98CD9534B199D1A651B299CFA149B399CB9738B598BA7C21B798A56317B899BF8427B999A15F16BB98995715
BC99975412BE99C59D4EBF99C69C49C099C7A254C298C39A49C398C49F53C498C39F52C699BE923EC799BB882FC998B98831CB98BA8F3FCC98BB974D
CD98B88E3FCF98B1812DD098AE7B26D199B79750D399A36C1DD499965F1BD599A5711FD799A87827D899A57321DA98A67E35DB99A78036DD98A57F36
DE98A27B32E099986A1FE1989E7730E298996D24E4989A7531E598987431E798967434E998916F2EE9996A370BEB988B6524EC988B6C32EE98815D22
F0987D5E27F0987D5E27F298785922F4995B370FF599654516F6985D3E12F898503912F998523F1CFB99534323FC9954411DFD9956431EFF984F3610
009AD39835029ADAA13C039ADDA744049AE1AF4F069ADDA33E079AE5AF4B099AE7B3510A99E9B5510B9AE6AC430D9AAD5E160E9ABB6E1C109AB16116
119ABA6C1A139ACD8222149AD78F271699BC6D1A1799CF8728199AE7A83F1A9AEAAD441B9AEEB44C1D9AF2BD571E9AE7A334209ACD8020209ACD8020
239AB56214239AB56214259AB36013269AD18421289AEBA93A2A9ADF962A2B99F9CB6A2C99F3B74A2D9AF6C15A2F9AF5C360309AE29A2D319AC7761C
3399F0B041359ADC9026369AD68923389AFACE6F399AE79F2F3A9ADC92293C9AF5C05B3D9AF8C7623F9ADF9428409AE8A131429AF0AE3C439AE9A73B
459AEFB042469AF1B13E479AF2B444499AEDA9374A9AF2B6494C9AF9CC6B4D9AF2B6484E9AF7C6634F9AE9A434519AEDAB3A539AEFAF40549AF9CE70
559AF7C968569AF7C766599AF0B243599AF0B2435B99EDAB385D9AECAC3C5E9AEAA430609AE9A433619AF6CD70639AE29C2D639AE29C2D659ADB9228
679AB26013689ABA69176A9AC3751B6B9AAF5D126C9AA24C0C6D9ABD6E196F9AC87B1E719AC3761C729AB96917739AEAAF44759AD48D28769AD99227
789AC77C1E799AD289237A9ACC83217C9AC0751D7D9AA6550F7E9AAF5F13809AB26315829AB26415839ABC711A849AA65610869AA858118799BD731B
899AB164168A9AC47C1F8C9AE7BD638D9AE5B85C8E9AD08C29909AE6BE67919AD3932E939AD7972D949AC88425959ABE771D979ACB8824999ADEAE51
999ADEAE519C9ADBA6459D99DEB7649F9AA960159F9AA96015A19AAD6517A39AB06B1CA49AD5A03FA59AD9AC54A79ACF912AA89AAB6517AA9AA35C14
AB9AB36F1BAD9AA76216AE99C78A27B09ACA953AB09ACA953AB29AD2AB59B49ACD9F47B59AC58A27B69AC99840B89AC58F32BA9ABB8128BB9AAA6A1A
BC99975412BD99BD862DBF9AC08B30C09AC7A255C19AC59E4DC39AC39948C59AC4A259C69ABF933FC79ABD903CC99AC09D53CB9ABF9F57CC9AC0A563
CD9ABA9346CE9ABB9B54D09AAC7724D29AA87320D39A996118D59AAB7925D59AAB7925D79AA87725D99AA57627DA99A67A2EDB9AA57829DD9A99671C
DF9A9E7022DF9A9E7022E19A8F5E1AE39AA08448E49A9D7C3CE69A977331E79A95712EE899926A25EA998B6729EB9A845C1DEC998D7138EE9A7E5619
EF9A7F591AF19A724C15F29A75521BF49A6F521FF59A6C5120F79A5D4417F89A523D18F99A503A13FB9A534220FC9A54421DFE9A56421EFF9955401B
009BD99F3A029BDA9F38039BDDA744049BE0A944069BE3AC45079BE6B24E099BE8B6540A9BE1A43B0B9BE8B14D0D9BC1751F0E9CC47920109BCB8022
119CD48C28139BC97D20149CE6AA44159CD88F27179BC3751E189BE9B14F1A9CD78D261B9BEEB1451C9BDF972D1E9BDB932A1F9BE5A133219BD38622
229BECA93A239CAD5710259BDA912A269BC7781C289BD88C24299BF3BC552B9CF4B94B2C9BE7A1332D9BF3B4442F9BF5BB4F309BF7C159329BD68923
339CF1B140359BDD9126379BE59D2E379BE59D2E399BECA7343A9BEBAC443C9CDE98323D9BF9CA683F9BF7C45E409BEBA32D429BE39A2B439CE89E2B
459BEFAD3C469BF6BF56479BF5BB50499BF3BA504A9BE89F2C4B9BF3B94C4C9BF4BC514E9CF2B84D509CEDA834519CF5BF57539BF3BA4F549BF4BD54
559BF8CA69579CF2B84B589CF7C7655A9CF2B84D5B9BF3BE575D9BF1B84C5E9BEFB54A609BEFB64D619BE9A534629BDC962F649CEAA838659BD68C24
679BB96917689BC0701A6A9BD186236B9BC3751B6C9BB463156E9BA8540F6F9BCD8221719BCD8221729BCF8625739BDA942A759CB46518769CA95710
789CD7922D799CE2A7437A9CEAB24B7C9BE8AF467D9BDB972D7F9BC57B1E809BB16215829CAA5A12839BAF6114849BC47A1E869BA2510E879BAD5F14
899BC67E208B9BE6B85B8C9BE9C26B8D9CDEA1398E9CDB9A2D909CDFA53D919BD69630939CBB721B949BC17A1F969BC17A1F979BCA8828989BDDA847
9A9BDA9F399B9BD2922A9D9BD69D3C9E9BC68222A09BAC6316A19BB9731CA29BB7711BA49CC78624A59CC98826A79BD7AA50A89BD6A64BAA9BB87721
AB9BCE9D46AD9BC99237AE9BBE7E21AF9BB3701CB19BD3AA57B29CD2A854B39BCE9F47B59CCEA450B79BC99538B89BBC7F23B99BC28827BA9BBD8225
BC9CA46317BD9B914C0FBF9BBC8428C09BC0882AC29CC39742C39BC9AD68C59BC29A4AC69BBE8E38C79CBC892FC99CB7822ACA9BBF9D53CC9CC1A665
CD9CBA9143CE9BB68936D09BB2812CD29CA26C20D39C84460ED59B9F691CD59B9F691CD79CAB7C2AD89BAB8032DA9BAD8D49DC9BA47729DD9CA67E34
DE9BA0762CDF9B9E7126E19B9A6C1FE39C9D7833E49C996E25E59B9A7633E79C967434E99B845819E99B845819EB9B744713EC9B865E1DEE9C896F38
EF9B84642AF19C7F642DF39B72521EF39B72521EF59B6C4F1DF79B583C11F89B472E0EFA9B4D3612FA9B4D3612FC9B564523FE9C564522FF9C574624
009DDCA744019DDEAD4E039DE0B155049DE1AF50069DE5B14F079CDB9C35099DE9B6540A9CE5AB420B9CE5AA400D9CC0741E0F9CD7912B0F9DE8AF4A
119DE39F2F139DCD8222149DC77B1F159CD88F27179DDC9328189DE8A5341A9CD78D261B9DF0B8501D9CE9A5341E9DF1B6491F9DEAA531219DD08321
229DB96716249DD48722259DD08221279DD28521289DDB90262A9DDC91262A9DDC91262C9DF0B1442D9CE69D2C2F9CEEAA37309DD68923319DEBA93A
339DEDAB3C349DDE9227369DEFAD3C379DFBCF70399DEEAF423B9DF7BF543B9CEDAA3B3D9DF2AF3A3F9DF2B03C409DF1B243419DF3B546439CE89E2B
449CF1B344469DF2B13E479DF8C762499DF4B94C4A9DF2B6484C9DF5BE544D9DF5BC514E9CF2B84D4F9CEDA730519DF1B03E539DF4BB50549CEFAE3E
569DF0AF3E579DF2B648589DF0B2445A9DF0B2425B9CF4C15B5C9DF5C25D5E9DEEAF40609DEEAC3A619DE09729629CCC7F20649DEBAD42659DF4C462
669DE49E2E689CC77A1D6A9DCB7E1F6B9DCF83216C9DC97C1E6D9DC1731A6F9DCC8020719DC1741B729DDE982B749CCB8122759DE09B2D769DB96C1B
789DEEBD5C799DEAB2497A9DF3D27F7C9CEBB9577D9CE9B34C7F9DE7AC42819DD58F26829DCF8723839DDC9A30859DDFA33C869DE6B04B879CCE8827
899DE1A3388A9DE2A8408C9DE3AC478D9DE0A7418E9DDA982D909CDFA53D929DBB721B939DD69937949CC48024969DDCA13A979DDDA641999DDDA946
9A9CD89C349B9DDAA3419C9DDBA33F9E9DCE902E9F9DB8711BA19DB9741CA39DBC781EA49DB9741DA59CC98826A79DA96116A89DC88928A99DD0942D
AB9CD29D3DAC9DD4A348AD9DD3A44AB09CD1A34BB19DD1A249B29CD2A854B39DB9791FB59D985210B69DA05B14B89CCA993FB99CC08526BA9CBF862C
BC9DAF711EBD9D873F0ABF9D823A08C09DBF8F3AC19DC49B4AC39DC49C4BC59CC19541C69DBF8F39C79DBC8B32C99DC09A4DCB9CBA8C38CC9DBE9D54
CD9CBA9143CF9DB58631D09DB28433D29D915614D39D965C16D49DAE7C27D69DB08A40D79CAB7C2AD89DAF8C45DA9DA77A2CDB9CA87E32DC9DA06F21
DE9D94621CE09C9A6B20E19D9F762DE39C9D7833E49D9A722AE59D9D8144E79D8E631EE99D7B4D18EA9D6D3D0EEB9C794C14EC9D7E551AEE9D8B723D
F09D836730F19D7F622DF29D7B5D26F39C785D2AF59D6F5829F69D685023F89D513A13F99D534221FB9D523D18FD9C574623FE9D533D15FF9D55411B
009EE0B155029EE1B55B039EE3BB65049EE1B050069EE1A944079EE0A237089EE3A83F0A9EE5AD480B9FC178230D9EE09E340E9FD08A29109EDC972C
119EC57A23139EE09B30149FD08523169ECA7E20179ED78F2A189EE8A333199EEBA8351B9EF5C4611D9ED287251E9EEAA5321F9EE7A12F219EE7A130
239ECA7B1E239ECA7B1E259EE59D2E269EE0972A289EB966162A9EF0B2442B9EE2992C2C9EF5B94C2E9EEEAB392F9FEFA934309EE09427329EC9791D
339ED18320359EF4B545369EF7C056379EF9C55F399EDC90273B9EFCD2743C9EFBCD6B3D9EF5B7483F9EDA8D24409FF6BC4F429EE8A233439EE59B29
449EE59E33469EF6BD52479EF4B646499EE79E2D4A9EF5BA4E4C9EF5BD524D9EF9C8654F9EECA6314F9EECA631519EF3B84A539EF0AF3C549EF1B140
559EEFAE3D579EE0982B589EEAA32E5A9EF1B4485B9EF2B6495D9EF4C05A5E9EECA938609EECA835619EDD9327639EEAA42F649EF3C262659FF3C15D
669FE9AB41689ECE82206A9EBD6D186B9EC97B1E6C9ED98F256E9ED389236F9ED08623709EE4A031729ECA7E1F739EC77B1F759EBC6F1D779EF1C76C
789EF0C467799EE5A6397A9EE9B34F7C9EEFC56B7D9EE6A83C7F9EE8B048809EE8B24D829EE4AC48839EE0A33D859FE3A437869ED6922D879EE0A135
899ED8962F8A9ECC84228B9EE1A63F8D9EE2AB448E9EE3AF4E909EE2AE4D919ECE8B29929EBB711B949ED7952B969ECA8726979EDCA139999EE0B155
9A9EE1B75F9B9EC987289D9EC17C209E9ED7A4489F9EA35812A19EAF6718A39EBD781EA49EAF6818A59E9D5210A69EB36E1AA89EA55C14AA9EC38325
AB9EB7741EAD9EC28323AE9F8F440AAF9EC5892AB19F9E5712B29EA66116B49EA66319B59EC18F3FB69EB5751EB89EAA6819B99EC59137BB9ECBA14E
BC9EC5943DBE9E8F4A0EBF9EAE701FC09EBF8526C19EBD8528C39EBF8B2FC59EBA8226C69EBC862AC79EBD8D35C99FBE9443CB9EBE9A4FCC9EBD974B
CD9EB99043CE9EB18030D09F995E17D19E955915D39EAD7F31D49EAE8131D69EB29049D79EAD8030D89EAA7A27DA9EA27022DC9E9D6B1EDD9E854D12
DE9F99671CE09E9C6F25E19EA17B33E39E9C742AE49E9C752EE59E9B7734E79E987635E99E784811EA9E794B15EB9E794B13ED9E8B6D32EE9E876629
F09E846934F09E846934F29E7D622DF49E70521DF59E6E5322F69E674C1CF89E52401DF99F53411EFB9E544321FC9E54401BFD9E533C15FF9E533B13
00A0DCA44001A0DBA33E039FD89D3704A0DFB158069FE3AE4B07A0D99933099FEBBE600AA0E9B44F0BA0D795310DA0E3A1330EA0D08B2E10A0E8AB3F
11A0E4A23513A0DD952A14A0E39E31159FE7A23116A0E6AC4C189FF1BA521A9FF0B4471B9FF7CC6F1DA0E69F2E1EA0F0B1411FA0ECA73520A0E49D2D
229FCE822624A0C8781D259FC8781D27A0E49A2B28A0C8781C2AA0F8C6612B9FF0AC382CA0F9C6602EA0F7BF542FA0F1AC36309FF6BE54329FE79D2B
339FE0993235A0F3B44437A0E1972C389FE1972B39A0D688233B9FF6BC503CA0F3B23F3DA0EFA9323EA0F0AB37409FF6BC4F42A0EDA42D439FEDAB3D
45A0F2B03B469FECA631479FF1AE3949A0F1AD384AA0F4B7474C9FF3B6494DA0F3B5454E9FF4BA4F509FF0AB35519FE19729539FF6C15A549FE9A333
569FDC932B57A0F8C86558A0F4BA4E5A9FE197285BA0ECA6315D9FF6C7655EA0E0982F60A0EDAA3861A0ECA93562A0EBAA3C64A0EBAA3B65A0D28828
679FECAC3B68A0E7A12D69A0E39D2E6AA0C87B1F6CA0D88F256DA0DC93276FA0F4CA6E709FE6A231729FDF992B73A0DB942B759FCE842477A0EBB34C
78A0E8AA3E79A0D087257BA0DC962A7C9FEEBF5F7EA0EAB24B7F9FDE9D3380A0E9B24B829FE8B14B839FE2A13285A0D58F2886A0DEA03788A0E2AA46
899FD9962B8A9FC982218BA0CE88248D9FD899338FA0E4B251909FE5B557919FD28D2693A0D8962A94A0DEA64196A0D59329979FDB9E3498A0D3932C
9A9FDBA23C9CA0DBA6459DA0C683249EA0CA8928A0A0B36C19A19FB66F1BA29FC27E21A4A0BA751DA59F9D520FA6A0BE7B21A8A0964A0DA9A0AC6517
ABA092460BACA0A45D14AEA0B7751DAFA0B26E1BB1A0C28324B2A0C38627B3A0D0A34BB5A0C99130B7A0D2AF61B8A0CB983CBA9FCA993FBB9FCA9C45
BC9FC48D2EBD9FC28D33BF9FB57923C09FBF8526C1A0C39036C49FC09037C59FC1943FC69FC49F52C7A0C4A359C9A0BF9645CAA0BC8F3BCBA0B88A3A
CDA0B07922CFA0A46C1ED09F995E17D2A0A97523D29FAF8235D59FB18637D69FB18C42D79FB08B42D8A0AB8136DA9F9F6C1EDCA098641ADDA0925E18
DE9F99671CDF9F885214E1A0A58747E3A0A3874AE4A09F7F3FE6A09B7938E79F906623E89F927033EAA06A370BEB9F71410FEC9F754813EEA0856225
F0A082652EF1A0836C3AF2A07A581DF4A06A4816F59F6E521FF6A0644616F89F513B15F9A0513A13FBA055411CFC9F574726FE9F56421DFFA0584A2A
00A1DFAD4C01A1E1B35702A1DCA64404A1DEA84406A1E5B55507A1E4AF4C08A1E6AE480AA1E8B6550BA1E4AF4E0DA1E09F360FA1EAAF4610A1DC9831
11A1DB963013A1D7923114A1E7A63815A1EDB34817A1C3751D18A1CD81241AA1EDAF421BA1F5C4601DA1EFB64E1EA1F3BB501FA1E9A22F21A1D18321
22A1EAA93E24A1E89F2C25A1E2982A26A1F2B44628A1EBA6332AA1FED77D2BA1F4B6472CA1FDD4772DA1F8C5612FA1EFAA3430A1F3B34232A1E29A30
33A1F4B54335A1F0AA3536A1F2AF3C38A1D3842139A1EBA4303BA1F7C45F3BA1F7C45F3DA1F1AF3D3EA1F8C05641A1EEA73141A1EEA73143A1E59B2A
45A1EFAB3746A1EDA83648A1F6BC5049A1F2B13E4AA1F1AC364CA1F3B3424DA1F3B6474EA1FACA6750A1E59D2F51A1F1B03E52A1E39A2C54A1F4BB50
56A1F5BD5357A1F7C45F58A1FACE6E59A1F8C9675BA1ECA42D5CA1F3B94E5EA1F0AF3E5FA1EEAE3E61A1F3BB5262A1EDAB3964A1E9A63765A1DC9228
67A1F1B84E68A1F0B74B6AA1DA90286AA1DA90286CA1C97C1E6DA1D084216FA1D7902D70A1ECB14772A1C2731B73A1C87D2175A1EBAF4477A1EEBA56
78A1ECB64E79A1B86A197AA1E8A8397CA1E8AB3E7DA1F0C76D7FA1EFC46980A1E9B34C82A1E5A83E83A1CF862285A1E4AB4586A1D5902988A1E1A237
89A1DF9E308AA1DA972B8CA1E7B8598DA1E2A63C8FA1E8BC6190A1CC872691A1C8832593A1BA711B94A1E0A84396A1CF8D2A97A1CD882499A1D39129
9AA1D99F399BA1DFB6629DA1DBA33F9EA1DCAA49A0A1BA731CA1A1AD6316A2A1B16918A4A1BE791FA5A1CE912EA7A1C48222A8A1B9741DA9A1BF7C20
ABA1B26E1BACA1CA8E2EAEA1C98B26AFA1CF9939B1A1CFA048B2A1CD9533B3A1D3AB57B5A1CFA149B7A1CEA14AB8A1C78C2AB9A1C48C2EBAA1C58C2D
BCA1C08628BDA1C69032BFA1C5943BC1A1BE8931C2A1C59A46C3A1CAAB63C4A1C8A65CC6A1C09039C7A1C5A359C9A1BE9340CAA1B07823CCA1A3681A
CDA1A3681BCEA1A87224D0A1B99346D1A1B58937D3A1AB7824D4A19F691FD6A1955C17D7A1A8792CD8A1A06A1CDAA19B661BDBA1935D17DDA1945F1A
DEA19A681CE0A19F6F21E1A1A17930E2A1A07B34E4A19F7D3BE5A19B7732E7A1875818E9A17E4E14E9A17E4E14EBA16E3E0EECA1875E1DEEA1825B1D
EFA1846022F1A180622AF2A17D602AF4A16F501CF5A1613F11F7A150340FF8A1513B14F9A1503A14FBA154401BFCA1564522FEA156431FFFA156431F
00A2DDA74301A3C8892F02A2D99E3A04A2C8892F06A2E7BC6007A3E7B65608A2E8B8570AA3E9B5510BA3E7AE460DA2E8AC400EA3D8922A0FA2E4A53B
11A2EEB64E13A2EEB85214A2EFB54B16A2EFB95517A2BD6E1B18A2C77A201AA3CA7E251BA2E29B2E1DA3E5A33B1EA2EEAB381FA2DC912721A2D28523
22A2D88D2724A3DC902625A2EFB65027A2F5BB4F28A2F5BF5729A2F9C6602BA2DC92292CA3F5BE562EA3ECA8392FA2EEA73030A2EFA83232A2F0B44B
33A2FCCE6D34A2F4B34037A2F4B74A38A2E49C3039A3F6BD513AA2FAC7603CA3E69C2B3EA3F5BC523FA2F4B54540A3E49B2E42A3C9781C43A2F4B94D
45A2F1B04146A3F5BA4D47A3F1B04049A3F4B5454AA2F8C1584CA2F8C35B4DA3F8C45D4EA2F8C35C50A3F3B95051A2F0AC3953A2EDA83554A2E2992B
55A2F2B13E57A2F7C56058A3F7C35C5AA3F1AF3D5BA2EEA8325CA3F3B84B5EA3EBA42F5FA2F7C86661A3F0B24262A2EFAE3D64A3EEAD3B65A2D38722
66A2ECAC3D68A3D88E256AA3D78C246BA3EAA6346DA2D185226EA2E199296FA3F3C66871A3EAAA3D72A2BE6F1B74A2DD962C75A2E6A23176A2EFBB57
78A2F0C26379A3E8AE497BA2EAB0467CA2EAB0467EA2F0C86E7FA2EDBE5E80A3EFC56B82A3E8AF4583A3EEC36785A2D18B2886A3EABA5A87A3E7B14B
89A2D38D258BA2E5AF498BA3E2A43A8DA3E6B3518EA2E7B85A90A2E4B25191A3E1A84093A2B66C1994A3E0A84296A2DC9E3297A2DB9D3499A3D79830
9AA2DBA33D9BA2E1B55B9CA3DBA6479EA2DAA23C9FA2E4C476A1A2C07B1FA3A2CB8A28A4A2D59D3BA5A3D8A74CA7A3C88724A8A3B56F1BAAA3B26D1B
ABA2B9751DACA2C88925AEA2CC902CAFA2D19B3BB0A2CF9837B2A3CD932FB4A2CD9738B5A2CEA04AB6A3BF832AB8A3C88D2ABAA3C68B29BBA3CA9B41
BCA2C69236BDA2CEAC5FBFA2C79942C0A3C49134C1A2C59740C3A2CAAB63C5A2CCB87AC6A2BE8B30C7A3C0913AC9A3BA8730CAA2B8842CCCA29D6017
CDA2BB9346CFA3B6832CD0A3B68732D2A2AF7D29D3A3B07D27D5A2AE8133D6A2A77221D7A2986018D9A38F5715DAA2905816DBA2955F18DDA298651D
DEA3A67F35E0A2A17528E1A3A37D36E3A39C7126E4A39C7329E5A29C7A39E7A3723D0DE8A3885A18EAA38D6626EBA2855A1BECA3835918EEA2815A1C
EFA3896F3AF1A27F6029F2A378571EF4A26B4A18F5A35D3A10F7A24A2C0CF8A34D3612F9A254421FFBA2533B14FCA3543F18FEA2533D17FFA255411C
00A4C07F2B02A4C8882E03A4D3953404A4D2953306A3E3B15107A4EAC16909A4E9B7550AA4EAB7540CA4C27A250CA4C27A250FA4DC9A360FA4DC9A36
11A4F2C46413A4E29D3014A4EEB24616A4EAA53317A4DA922B19A4EFBE611AA3CA7E251BA3CB7E201CA4F1B5471EA4DE9A351FA4DE952A21A3DD9227
23A4F7C25A23A4F7C25A25A4D3872527A4F0B04128A3F6C25E2AA4FBCD6C2BA4FDD4772CA4F3B03C2DA4F7BE532FA4F8C25A31A4F2B44832A3E39A2C
33A4D6872234A4DB8E2636A4F4B44238A4E3982939A4F6BA4D3BA4F5B5443CA4F3B5463DA4E8A02F3FA4E8A03040A4F9C96641A4F9C25943A4EEA937
44A3F0AC3A46A4EFA83147A4F7BE5349A4F3B4444AA4EDA9374BA4F7BD514DA4F6BA4D4EA4F6BC4F50A4F6BD5251A4F9C86453A4F9C76354A4F6BE56
55A3F7C35D57A4F4B84A58A4F5BC5059A4F4B94D5BA4F6C25D5DA4F6C15A5EA4EDA7315FA4F2B74A60A4F0B03E62A4EEAB3764A3EEAD3B65A4F2BC57
66A4EDAB3768A4DD942969A4EBA7346BA4D387226CA4D9912A6EA4F0B84F6FA4ECAC3C70A4D9902872A4D9902873A3E29C2C75A4DF992C76A4F0C469
78A4EBAF4379A4E8A93A7BA4ECB54D7CA4E8A8397DA4E7A93C7EA4E8A93A80A4EEC16282A3E8AF4583A4E8AF4684A4EAB55186A4E8B34E87A4E8B34F
89A4E8B7558AA4EBBF638CA4E2A4388DA4DD9C2F8FA3E5B35290A4DFA13691A4DDA03893A4E1AE4E94A4E2AD4996A4E1AC4997A4E2B15298A4DDA137
9AA4C986289BA4DEAA489CA4DDA9489EA4CD8924A0A4D79E3CA1A4D8A13FA2A4C17E25A4A4B8721DA5A4A15611A6A4B26B19A8A4B8741EAAA4C48322
ABA4B06A19ACA4CE9637AEA3D3A144AFA4D4A54BB1A4D2A247B2A4CF9A3BB4A4B16E1BB5A4CB973DB6A4C98F2DB8A4CC993CB9A4C99437BBA4C68E2F
BCA3C48B2BBEA3C99D48BFA4C89C46C0A4C79942C1A3C4943BC3A4C59A46C5A4C8A85FC6A4CCB87AC7A4BF903BC9A4B57F29CAA4AF7520CCA4B57F26
CDA4AB721ECFA4BA9142D0A4B88C3AD1A3B99246D3A4B79248D5A4925714D6A4905614D7A48C5213D8A4976018DAA4976119DBA48D5514DDA4AA8640
DEA3A67F35E0A4A88A49E1A4A58542E2A4A3823FE4A49A6F26E6A3723D0DE6A47D4B12E8A48B5E1BEAA38D6626EBA38D6B2DECA48D6B2BEEA4896A30
EFA4886E39F1A47F5E23F2A47A5C27F3A4795E2AF5A46B4C18F6A453330EF8A453401CF9A4544322FBA455401AFCA455421CFEA455411CFFA4553F19
00A5D5983501A5D2943303A5C07E2B04A5C07E2B05A5C4822C07A5E5B35109A5E7B24D0AA5E7AD440CA5D6922F0DA6EDBC5B0EA5D7922E0FA5D69231
11A5F1C26113A5ECAE3F14A5EDAF4016A5EAA83817A5E3A03718A5B260151AA5E6A3361BA5DA922C1DA6F6C25D1EA5F6C35F1FA5D98E2620A6E29929
22A5DB8F2624A5F0AD3B25A5F6C35F26A5EDA83728A5EFAF4329A5F1B4492BA5FCCF6E2CA5F6BB4E2EA5F4B5432FA5F8C25830A5F1AE3C32A5FBCB68
33A5F4BB5335A5D7892236A5E59A2937A5DD902739A6E093263AA6DF92263CA5F3AF3A3DA5E195273FA5CE7E1F40A6DF932741A5EEA83543A6FFDC83
45A5EBA43345A5EBA43348A5FDD17349A6FCCF6F4AA5F6BB4E4CA5F7BE534DA6FCCE6D4EA5FCCE6E4FA6FCD07052A5FDD47853A5FFDA8254A5F8C35B
55A5F9C76357A6F3B34258A5F3B44359A5F1B9535BA5E69E2E5DA5F2B4445EA6F7C35D5FA5EBA43161A5F0AF3C62A5E69D2B64A6E49C2B65A5FAD277
67A5EEAD3A68A6F5C25E69A5F8CE726BA5C87C246CA5EFBB586EA6F3BF5B6FA6F4C46270A6F1BB5472A5D78D2574A6DF982B75A6DA912677A6CC8224
78A5F2C56879A5E5A2337BA5ECB44B7CA5E0992A7DA5E6A5357FA5EEBF5F80A5F1CA7182A5F3D28083A5EFC56B84A5EBB85686A5E8B04A88A5E6AB41
88A5E6AB418AA5E7B14B8CA5CC86278DA5D48E268FA5DE9D3090A5E0A23691A5DCA54592A5D18C2795A5E8C36F96A6E1AC4997A6DEA33999A5DFAE52
9AA6D6952C9BA6D798319DA5E3C1729EA6D396349FA5C88322A1A6BA741CA2A5C88523A4A5AB6215A5A5A25711A7A5B8721CA8A5CC8E2DAAA5D0932E
ABA5C07E21ADA6CB8E2BAEA6D4A245B0A5D3A144B1A5D5AC57B2A5CD932EB4A5B4721CB5A5BB7B20B6A5BE8023B8A5C38728B9A6CC9D46BBA6C69034
BCA5C38A2ABDA6BE8326BEA5C8983FC0A5C59135C2A5C4943DC3A5C69A47C4A6C69E4EC6A6C39743C7A5BB8428C9A6A86D1ECAA59E6018CCA5B47C22
CDA5B7842CCEA6BC9445D0A5AE7924D1A6BA964CD3A5B7944CD4A6A26A1CD6A58C5112D7A5996219D9A58F5614DAA58F5715DBA6A87B2DDDA5A87F33
DEA6AA8741E0A5A6843FE1A5A4813CE2A5A3823EE4A5895716E5A67A4510E7A6845416E8A5865718EAA58B601DEBA5917235EDA588601DEEA586601F
EFA5856122F0A584662CF2A57D5F29F4A6735826F5A56B4E1BF6A5583A13F8A54D3511F9A6554320FBA655411BFCA5553F19FEA5553F18FFA555411B
00A7CC8D3102A7CD8E3103A7CB8C3004A7C2812C06A6D9A34707A7D4933009A7E9B8580AA6E6AB410BA7EBBB5B0DA7EAB24A0EA6CD872A10A7EAAE43
11A7E6A94012A7E5A23414A7D58D2915A7E7A43617A7F4C86B18A6C2731C19A6E49D2F1BA7F3BC531CA7EDA9351EA6E79F2E20A6E2992920A7E69E2F
22A6F1BC5A24A7F1AF3E25A7F5B94B26A6F0AD3A28A6ECA63529A7F4B5442BA7F2B54A2CA6FAC8632EA6FBCC692FA7F1AE3C30A7F6BA4A32A7F8BF52
33A7E9A43835A7D5862136A7EFA62E38A7D7882239A7C6741A3AA7C7751B3CA7E89D2B3EA7E295273EA7E2952740A7EEA83541A7F3B44443A7FFE18B
45A7FCCB6846A7F5B94D47A7E39C3149A6FCCF6F4AA6F9C45B4BA7F7BE524DA7FBCA654EA7FED77B50A7F9C55D51A7F5B74753A7FDD47754A6FFE18C
55A6FACC6B57A6F3B34259A7ECA7345AA6E79D2A5CA7F4B94C5CA7F4B94C5EA7F6C0585FA7E7A33561A6F3BC5262A6EFAD3C64A7EBA83865A6F5C15A
66A7F5C35F68A6F5C25E6AA7ECAA386BA7F9D1776DA6F0B74C6DA7F3C05C6FA7F2BE5A71A7E8A63872A7DB942D74A7ECAD3E75A7EAA83576A7DB942A
78A6ECB14679A6F5D0797AA7F4CD737CA7D8932C7DA7D48C277FA6E8AB3F80A7E4A23282A6F6DC8F83A6F0C97085A6E7B04986A7E6AA3E87A7E6AA3E
89A6EABB5C8AA7ECC2678CA7E9BA5B8DA7E9BB5D8EA7E7B55490A7E3AB4492A7BB711B93A6D89A3594A7DC9D3495A7CF8B2897A7DB9B2E98A7E2AF4E
9AA7DEA43D9BA6D798319DA7DBA23E9EA7DA9F37A0A6CA8A2AA1A7D8A03FA3A6C27F22A3A7DBA746A5A7D8A64AA7A7CE8F29A8A7CC8B27A9A6C17F22
ABA6CD9639ADA7BE7E25ADA7BE7E25AFA6D3A144B0A6D6AE59B2A6D1A148B4A7AA6618B5A6AF6C1AB6A79E5812B8A7C78C2BB9A7CB9B42BAA6CDA14A
BCA7CA9940BDA7B57A27BFA7C48D30C1A7BB7F23C2A7C18B2FC4A7C6A052C5A7C2943DC6A7C2933DC7A6C19540C9A7BA8329CAA7BB8931CCA7AF7722
CDA7B37B22CFA6B88C3BD0A7B88B39D2A7A2691BD3A7905413D4A79A6018D6A78C5012D7A78E5413D8A7A97827DAA69A641BDBA6A87B2DDDA7AF9355
DEA7A88239DFA7A47A2EE1A791601DE3A77D4710E4A7743D0CE5A67A4510E7A7956C26E8A798793DE9A7946F2BEBA6927336EDA77B5015EDA77B5015
EFA77C551BF0A77B5519F2A77F6735F3A779612FF5A7684C1DF6A65C4117F8A6523E1BF9A7564523FBA7564522FCA655421DFEA755411BFFA755411B
00A8CB8B3001A8C2812C03A8D3973704A8DDA74506A8DA9F3B07A8C6852E09A8E6B0490AA8E6AB420CA8ECBA580DA8EFC3660EA8D592310FA8D68F29
11A8EFB95213A8EBAF4414A8E09A2E15A8E6A13317A8D9943218A8D48E311AA9C0701B1BA8D98E261DA9EDB0451EA8ECAC421FA8D98D2621A8EEAA36
22A8F1AE3A24A8ECA43025A8EFB04526A8F5BA4C28A8F8C45C29A8FFD97F2BA8F2B74F2CA8F7BD522DA8FBCB672FA8FAC65F30A8F9C45D32A8F8BF54
34A8FFE28D35A8FAC66036A8F0AA3638A8CB791D39A8E79D2C3AA8E296283CA8E59C2D3EA8DE91263FA8EFA83240A8DC8F2642A8FED37443A8FFDD84
44A8FAC55C46A8F9C15648A8F2AD3749A8F9C35A4AA8FAC7604CA8F6B8474DA8F6B8484EA8EDA73450A8FAC86352A8F8C15852A8F8C15854A8FCCF6F
55A8FFDD8557A8F2B34458A8E59E305AA8F6BE545BA8EFAA335DA8ECA5315EA8F7C55F5FA8F0B14261A8ECAC4062A8F3B84B63A8F5C15A65A8F5C059
67A8F2B74A68A8EDAC3A6AA8F2B94F6BA8F0B3456CA8F6C9696EA8F0B5496FA8F4C56371A8D0852472A8E8A43173A8F4C86975A8D8912C77A8E39E31
77A8E39E3179A8F0BF5D7BA8F3CC727CA8DF9B307DA8EBB44D7FA8E7A83A80A8E8AC4081A8E7A83983A8EEC26585A8EAB65286A8E6A83B87A8E1A135
89A8ECC1668AA8E5A93D8CA8E8B7558DA8F0D1818EA8E7B45290A8EAC06691A8CF8A2793A8C77F2094A8C9822296A8C17A1F97A8D5942D98A8E4B85E
9AA8D28F279BA8DB9E369DA8CE8B269EA8C27C1F9FA8C88524A1A8DAA646A3A8D7A243A4A8D9A544A6A8D1922BA6A8D1922BA8A9D59E3CAAA8D39B3A
ABA8C5872AACA8D6A445ADA8D7AE5BB0A8CD9230B0A8CD9230B2A8BF7F21B3A89D5511B5A8AD6919B6A8934A0DB8A8CB9637B9A8CA9433BBA8B97B22
BCA8CA993EBDA8CEAA5CBFA9CA9D47C0A8C59032C2A8C59A48C3A9C08A2DC5A8C59B48C6A8BC872FC7A8BA852DC8A8B37B28CAA8B57E26CCA8B37B22
CDA8A86E1DCEA8B17B24D0A8B78D3FD2A8A36A1CD3A8965B16D5A88F5413D6A8986019D7A8A16B1FD8A8AB7A28DAA8AF8B43DBA8AE8A42DCA8AA8034
DEA8A78039DFA8A27428E1A88A5615E2A87E4810E4A87A440FE6A895681DE7A8997839E9A8967433EAA895783BEBA8917337ECA87F5316EEA8886627
EFA8784E16F1A8826A36F2A87D612DF3A876561FF5A86C5528F7A84B320FF8A8513A16F9A8543F18FBA856431FFCA8574623FEA8564623FFA855401A
00A9D4983802A9E1AD4B03AAC17F2B04AAC3812C05A9CD8D3107AABA782C09AAE8B85A0AAADFA0370CAAE8B85C0DA9E8AE460EAADB973010AAE6A334
11A9EBAE4113AAE6A33614AADD982F15AADB942C17A9E39C2D18AAEEB04019AAE9A6361BAAB765161DA9EDB0451EA9FAD57F1FAACA7B1E21A9F4BA4E
23A9F9C96523AAF6BD5225AAF9C55F26AAF7C15A28A9F9C55E2AAAFBCC692AAAFBCC692CAADC90282DA9F5B5422FAAF9C15730AAF9C15532AAFAC65E
34A9F7BC4D34AAF9C25737AAFAC35838AAF1AE3D39A9E89E2E3AA9EAA02D3CA9FBC75F3EAAE295273FA9DC8F2540AAE4982842A9F5B74943A9FBC963
44A9F6B94B46AAFDD06F48AAFBC76149AAEFAD3D4AAAC26E184CA9F7BA4B4DAAF6B8484FAAFCCE6B50A9F8C25851AAF6BA4C53AAF6BB4D54A9F6BA4C
56AAFFE28D57A9EEA93658AAF6BD515AA9E79F2E5BAAE69C2C5CAAF1AF3D5EA9E9A12D60A9F0AF3E61AAF1B13F62A9D1862664A9F3B94E65AAF7CC70
67AAF4BD5568AAF4C05869A9EEAF3E6BA9F0B3446CAAEFB1416EAAE8A2306FAAE9A63571A9E39D2D72AADD962C74A9E0982975A9D8902B77AAD58C28
78AAF3C66779AAF1C05D7BAAF1C2627CAAE4A1327DAAEEB9547FAAEEBB5780A9EAB24981A9F1C86E83AAE9AE4384AAE9AE4486AAD9922788A9EAB958
89A9E9B6538AAAEBBE5F8CAAEBC0658DAAEFCD7B8FAAE2A63C90AADA962A91AAE2A73F93A9C77F2095AAD6953095AAD6953097AAB66C1998AABA721E
9AA9CF8C299BA9E2B4589CA9E1B2549EAADDA8469FA9DBA749A1A9C58122A2A9B76F1AA4AAD29128A5A9C78425A7AAD49B38A8A9D59E3CAAA9D59E3D
ABAACE9537ADA9CB8E2BAEAABE7C20AFA9B6731EB0A9C88A29B2AAC07F22B3A9CC9332B5AAC48728B7AABB7B22B8A9CFA046B9A9C88F2FBAA9B97A20
BCA9CA9A43BDAAAF7122BFA9CA9D47C1A9C9A04DC2A9B17421C3AAB0721DC4A9C39A4CC6A99E601CC7A9BD8C37C9A9AE7421CAAAAF751FCCA9B57E24
CDA9B47E27CFAAB7842DD0AAB48029D1A9AD7620D3A9975C16D4A9A97320D6A9B28A3CD7A9B38D42D9AAB39450DAAAAF883DDCAAAC8B47DDAAA37326
DFAA844C11E0AA7B420EE1AA8A5515E3A97F4911E4AA95661CE6AA996F26E7AA976C23E8A9906420E9A9997F45EBA98F6927EDA9875F1EEEA9855D1B
EFAA86662AF0AA7E5B20F2A977541BF4A9694817F5A9694F1FF7A9513913F8A9513B15FAAA513811FAA9533B14FCAA513912FEA956431EFFA9564523
00ABC2802C01ABC17F2B03ABBD7A2904ABB5702506ABBC782907ABC4832D08ABDFAA4A0AABE6B04D0CABE7B4540DABE19E300EABE4A63D10ABE9A839
11ABEFBC5712ABEEB64E14ABEDB64F15ABE8A22F16ABE29C2F18ABF9D2781AABDF972C1BABBB69181DABC7781D1EABF3B7491FABE39C3121ABF0AF40
22ABF6C46023ABF4B84825ABF5BF5726ABF4B54528ABEDA73529ABF8BF542BABFED5772CABE39B312EABF9C1562FABF4B44231ABF5B33F32ABF6B745
33ABF8BC4E35ABEAA23136ABF2AE3A38ABDF932939ABF3B2413BABFBC8613CABF0AA363DABE59A2A3FABE0932740ABE1952741ABDD902543ABEEA732
45ABF6BD5346ABF7B84747ABFBC75F48ABF8BD4F4AABE79D2B4CABF9C1564DABFAC55E4EABF9C35A50ABF1AD3B51ABF7BD5053ABF6B94954ABF9C55D
55ABFDD27357ABEFAB3958ABF3B84D5AABF4B5445BABD182205CABEEA9355EABE89E2B5FABF1AF3C60ABF1B24162ABF5BF5664ABEFB75365ABDE9327
67ABF0AF3C68ABDC932A6AABF7CA696BABF2BC556CABE39C2D6DABDE95296FABD78C2571ABE4A03372ABEAA83673ABF5C76775ABF5C96C76ABEEB246
78ABEFB74E79ABECAF427AABEEB9547CABE8AA3E7DABE9AA3B7FABF6D78580ABEBB04682ABEBB44D83ABEEBE5E84ABF1CA7186ABCD852587ABDE9D35
89ABE5AA408AABE9B6538CABEFCD798DABE8B6548FABE5AC4490ABE6B35092ABEAC36B93ABECC97794ABE9C36E96ABCD8B2E97ABC7802199ABD8962B
9AABD5952E9BABD69B3A9DABCD8A289EABC17B1FA0ABCB8B2CA1ABDBA23DA2ABDAA03AA4ABCF9130A6ABD59830A7ABC98929A8ABD4A146AAABCA8D2D
ABABCF922CACABC68625AEABB36E1BAFABC48526B1ABD19C3FB2ABD2A042B4ABC78928B5ABBE7E22B6ABCC9A3FB8ABD4B266B9ABCE9F46BBABCB993D
BCABCEA653BDABC68D2DBFABB3741FC0ABBA7D22C2ABC79C48C3ABA8691AC4ABBF8E39C6ABC59B48C7ABC39642C9ABB17721CAABBB872ECCABB67F26
CEABAA7220CFABB37D24D0ABAD7724D2ABB99042D3ABB58F47D4ABB58D42D6ABB18330D7ABB49046D9ABB69C5DDAABB49858DBABAC8235DDAB945F1A
DEABA17022E0AB814911E1AB824C12E3AB92611AE4AB97681EE5AB90621FE7AB9B7A39E8AB997837E9AB967332EBAB885D1AECAB8C6A2CEEAB896728
EFAB866529F1AB7A561BF2AB7A5D27F3AB6F4E1AF5AB614315F7AB533E1AF8AB564421FAAB574725FBAB543F18FCAB513912FDAB503811FFAB513912
00ADB8742701ADC2802C03ADCD8D3104ADD89A3605ACC8872E07ACD89B3609ACE3AA430AACE7B34E0CADDFA23E0DACCC85290EADE8B35210ACEFBC59
11ACECB14513ACEFB74D14ACECAC3C15ACEDB14417ACF3BE5818ADFAD47B1AACEAA7381BADE09A321CACD58B2A1EACF1AF3B1FACDC932B21ACE69C2B
22ADF7C05624ADF9C45D25ADF4B44326ACEFA83328ADF7BE5229ACFBC9642BACFAC65F2CADFFE4902DADF4B3432FADF8BF5231ADF6BB4F31ACF6B643
33ADF3B03D34ADF4B13E36ADECA63637ACFAC35939ADFAC2563AADF6B6433CADFBC65E3EACCF7F203FADEA9F2B40ADE59A2941ADF5B74943ADE69E31
44ADF6B94B46ADFAC55C47ACFFDB8049ACF3B4444AACEEA8364CACF8C1574DACF3B03B4EADF8BE5150ACFDD17251ACFED27352ADFED37554ADFFD87C
55ACF6BB4E57ACF7BF5558ACE89F2D5AACF5BB4E5BADFBCE6D5DACF1B2435EACF2B2415FACF7C25B61ACFCD57962ACF9CB6A64ACF1B24465ACE8A232
66ADF5BE5468ADF5BE566AACE39A2B6BACD98E266CADECA6306EACE49F326FACF2BB5370ACE49D2F72ACEEAF3F73ACE8A33175ACF7D07776ACF0B950
77ADDA932A79ACE8A6357BADCE83227CACD58C267EACEFBC597EADE19E3180ACEBB04582ACEBB24883ACEEBF5F84ADECB85486ACECBE5F87ACEFC66C
89ACE6AE478BACE9B5528BACE9B5528DACEABC5E8EACE4AA4190ACEABE6291ACE6B14D93ADE9C06694ADEBC67296ACEAC57197ACBE792598ACCB882A
9AACE2B2549BACE3B4569CADE6C16C9EACD69C3CA0ACCE8B25A1ACD7A349A2ADC78322A4ACC68222A5ACD1912BA6ACD79B32A8ACD29632A9ADD8A444
ABACD1942EACACD39833AEAC994E0EAFAC91450BB1AD9D5411B2AC984E0EB4ACC69039B5ADAD6819B6ADB77721B8ACB27324B9ADB57827BBACCC9B40
BCACC7943ABEACB47621BFADB6781FC0ACB87E28C2ADA86819C3ADB57B26C4ACBA8026C6ADC3933BC7ADBB862FC9ACBD8A32CAADC19848CCACBB8A35
CEACB88C3CCEACB88C3CD0ACB78834D2ADBC9A52D3ADB78D3DD5ACB69047D6ADB99C59D8ADB28B40D8ADB28B40DAADB08D45DBADA87725DCADA47221
DEAC8A5314E0AC814A11E1AC9C6D24E3AC93631DE4AC93631CE6AC9B7733E7AC9B7835E8AC9A7A3AEAAC936F2DEBAD825517EDAC89682DEEAC81591A
EFAD86672CF1AC734E1BF2AC7B5D26F3AC745824F5AC5A3C13F7AC55411BF8AC564420F9AC564521FBAD564421FCAC574827FDAC564521FFAD584A2A
00AECD8D3101AED1923303AED3943305AECF903206AED1913207AEC8872F09AED395360AAEDDA03B0CAEC67E250DAECE892C0EAEE8B04A10AEEAAD40
11AEF1C16012AEF1C15F14AEE9A63415AEF2BD5617AEF2BA5118AEF1B5481AAEF3BA4F1BAEF2B64A1CAEEFAE3E1EAEF2B64A1FAEFBD17321AEF2B342
22AEFDD77F24AEFED67B25AEFED87D27AEFAC66027AEFAC6602AADF7BC4E2BAEF1AB362CADFFE4902EADFBC7602FAEF8BE5031AEF9C66032AEFAC359
33AEF9C15535AEF9BD4F36AEFBC55C37ADF6B64239AEF9BD4F3AAEEBA3303BAEE8A1333DAEFBC4593FAEEAA23140AEDF912642AEDE922943AEDF932A
45AED98B2546AEFBC96447AEF8BC4C48AEF9C0534AAEF9C1564CAEFED2724DAEFAC3594FAEF8BF5250AEFAC45B51AEF7BB4D53AEFCCB6854AEFFDB82
55AEFFF0A556AEFFDC8358ADFAC96559AEF8C2595BADFBCE6D5CAEFFD97F5EAEFED87E60ADF8C66161AEF6BE5462AEF8C76264AEF0AC3766AEF5BF56
66AEF5BF5668AEF9CE706AAEE49D2D6BAEDE94276CAEEBA5306EAEECA9376FAEEEAE3D71AEF7CD7072AEF5CB7074AEE8A33274AEE8A33276ADEEB347
78ADDC932779AEDD95297BAEBF70197CADD78F287EAEEEBB577FAEE5A53880AEF1C36582ADF0C26483ADEFC26385AEF0C76C85AEF0C76C87ADEDBD5D
89AEF0CC768BADEAB7558BAEEDC1648DAEE9B8568FAEEABD6090AEE6AF4992AEE4AC4492AEE4AC4494ADEBC67296AEE6B75A97AEE3B04D99AEE7BE66
9AAEE6BC639BAEE8C5739DAEDEA7429FAEE4BC659FAEE4BC65A1AEDAAA51A3AEDAA546A4AEDCA948A5AEDFB55DA6ADD9A340A8AED9A545AAAEBC771E
ABAEA45A13ACADC68627AEAE8D3F08AFAE974C0DB1AE9A500FB2AE964B0DB3AE9C5310B5ADAD6819B6AEB16E1BB8AEB06E1BBAAEA96618BAAEA96618
BCAEA15C14BEAEC3892ABFAEBD8024C1AEAE6F1CC1AEAE6F1CC3AECAA556C5AEC29037C6AEC69D4BC8AEBF903BC9AEB88027CAADC19848CCADB07722
CDAEB27921CFAEB7852FD0AEB88933D1ADBA9447D3AEB99448D4AEB58735D6AEB69249D7AEB48D41D8AEB28A3EDAADB08D45DBAEA26E1FDDAE99651C
DEAE99651BE0AD854F13E1AEA37C34E2AD9B6B1EE4AE9D7834E5AD9D762FE7AEA18B55E8AE885C1EEAAE8E6522EBAD825517EDAE8C692AEEAE89692D
F0AE846831F1AE7D5D24F3AE71521DF4AE6A4F1FF5AE5A4219F6AE55421EF8AE55411CF9AE56431FFBAE564421FCAE55411BFDAD574726FFAD584A2A
00AFD79A3502B0CA8A2F03AFD2933305AFD1933505B0E3B04E07AFE2AB4608AFE2AD480AAFCE8C2E0BAFC6822C0CAFC178230EAFECBA5910AFEDB54D
11AFECAF4213AFEEB24614AFEDB44D15AFF0BA5317AFEDAD3F18AFF6C6641AAFEBA9391BAFF2B74B1CAFF3B74A1EAFF2B3421FB0FDD87E21AFE59C2B
22AFE6A23A24AFE79E2D25B0F4BA5027AFFBCA6628B0FBCB6629AFEFA7312BAFF5B4422CAFF8BC4E2DAFFDCE6B2FAFFAC45A31AFF7B84732AFFDCF6D
34B0E9A13235AFF6BB4F36AFF3AD3738AFF4B23F39AFFAC0533AB0F4AD363CB0EFA7323DB0EBA3313FAFF6BA4E40B0F9BF5441AFE7A03343B0F6B440
45B0F6B54246B0FBC65C47AFF8BB4B49AFFAC3594AAFF9C25A4BAFFBC7614DB0FBC55C4FAFF9C25950B0EAA02E51AFF8BF5352B0FAC55D54AFFAC65F
55AFFFDA8057AFF7BD5058AFFBCC6A5AAFF5B7475BAFF1B03F5CAFF5B94B5EAFF8C25A60AFF8C55F61B0F5BC4F63B0F8C55F64AFF2B13F65AFFBD174
66B0F3B84C68B0FEDC8669AFF7C6626BAFEDAA386DAFF2B84C6DAFF2B84C6FAFEFB03F71AFF2BC5572AFD9902973AFE49C2B75AFF5CA6D77AFF1BB55
78AFF0B95079AFF0BA557AAFF1C3647CAFEEB9557EB0BB6B187FB0C6791E80AFECBC5F81AFECB75383B0E8AB3F84AFE7A93B86AFE6AC4488B0EBB753
89AFE8AD428AAFE4A63A8CB0EBBC5C8DB0E6AE478EAFDE9C3190B0D8932891AFE5AE4793AFE6B24F94AFE2A73D95B0E7B85A97AFE2AC4799B0E7BC62
9AB0E6BC639BAFE3B3559DAFE6BF6A9EB0DEA743A0AFDFAC4BA1AFDCA848A3AFD8A244A4B0DCA846A5AFDCA949A7AFD49630A8AFD19129A9AFD19129
ABB0D5A44AACAFAB6316AEAF984D0EAFAFAD691DB1B0BB781FB2AFB8751DB3AFA15913B5AFCC9332B6B0CF9B3BB7AFC78A29B9AFC88C28BAB0BA7B21
BCB0C18424BDB0BB7D21BFAFC89539C0B0C48C2DC2B0BA8026C3AFC89C47C5AFB67B22C6AFC39C51C7AFBF8F3CC9AFA06117CAAFA76A1BCCAFB37A23
CDAFBA8830CFAFAA701ED0AFB37C23D1AFB5832ED3AFB3822CD4AFB79043D6AFB48939D7AFB6964FD9AFA46F1EDAB0A87626DBAFA16D1DDDB0935D18
DEAF905A17E0AF8F5A17E1B09F7022E2AFA0762BE4AFA17D38E5AF9C7127E7AF9C7B3AE8AF96702CEAAF895D1BEBB0845A1CEDAF835A1AEEAF835C1D
EFAF856325F1B07A561AF2AF6C4816F3AF6F501DF5B056431FF6AF56431FF8AF55401AF9B0564523FAAF543F18FCB0533B14FDAF564523FFAF55411B
00B0D0903202B1E2AC4703B1E2AB4604B1E2AD4A06B1DFA53E07B0E3AD4A09B1D495340AB1DCA03B0CB0C47E280DB0EAB34D0FB0EFC16110B0EEBB56
11B0F0BF5C12B1F1C16114B0EEB64E16B0CF842417B1E6A53A18B0F0B44719B1F2B84D1BB1E09A321DB1F3B94E1EB0F3B5451FB1FDD67B20B1F7C35C
22B1E39A2E23B1FDD67A25B0F4BA5026B0F4B44228B1F5B6442AB0F6B6452BB0FAC65F2CB1F6BA4B2DB0FBC9632FB1F9C35B30B1DE932A32B1EFA732
34B1FDCB6535B1F7B94936B1E79D2E38B1F7BB4D39B1F8BA493BB1F1AA363BB1F1AA363DB1FBC2573FB1F9BE5040B1F8BA4941B1F5B23E43B0F6B440
44B1F5B13C46B1F8BB4D47B1FAC35749B1F3AF3B4AB1F4B03C4CB1E093264DB1F5B13C4EB1F8BE5250B0EAA02E52B0FAC55D52B1F8BC4E54B0FBC760
56B0FFD87D56B1FBCA6558B1F9C1575AB0F9C7635BB1EFAE415CB0F4B6475EB0FDD5795FB0F7C15761B1FCD17362B1FBCE6D63B0F8C55F65B1F0B143
67B1F0AD3A68B1F3B84B6AB1F9D1776BB1EBAB3E6DB1EEB1476DB0F7CA696FB0F3BC5371B1DE962D72B1CA7C1F73B1EAB04B75B1F0B54A76B0F4C462
77B1EBAB3D79B0F1BD577AB1E9AE477CB1F1C3657DB0E9AC427FB0C6791E81B1DD962982B1DD952883B1D0882685B0E7AA3E86B0EBB44C87B0EDBC5B
88B1ECBC5C8AB0DD9B328CB0EBBC5C8DB1D48F298EB0CF8A2A90B1BE731B91B0DE9E3292B1D28D2994B0E3A94096B1E0A23797B0E8BF6798B1E2AC47
9AB1E9C6749BB0E5B85C9DB0E0AA479EB1E4B85EA0B1E1B052A1B0DEB159A3B1BB731CA4B1D99E37A5B0DCAA4AA7B1DCAB4CA8B1D8A549AAB1D29837
ABB1DDB562ACB0CE983FAEB1D6A448AFB0C28225B1B1B9771FB2B1C38324B4B1D2A348B5B1D5AA54B7B1DABF79B8B0D5B364B9B1CFA24CBBB1A66217
BCB1BE8022BEB1BE8123BFB1CCA451C1B1BF862AC1B1BF862AC3B1A36117C5B1B17420C6B0B47921C8B1C29B51C9B1B27925CAB1B57C22CCB1BF913D
CDB1C09848CFB1C2A662D0B0985C18D2B1BB9548D3B1BC9C55D4B1B68A3AD6B0B17F28D7B1B48D43D9B1A26D1EDAB19A631ADBB0965F18DDB0935D18
DEB07F450FE0B09C6C21E1B09F7022E2B09A691DE4B1A17E3AE5B19A6E23E6B19C752FE9B1957333EAB18B611EEBB0845A1CEDB1886425EEB0876222
EFB084642AF1B16B4616F2B1775D29F4B0654C1EF5B1543E16F6B1553F19F8B1564420F9B0564523FBB1564420FCB1574725FDB055411CFFB056431E
00B2E3B04E01B2E2AC4703B2E3AE4B04B2DB9F3A06B2D1913207B2D89B3708B2DB9E380AB2E2AC4A0BB2C37E290DB2E1A1380FB2E9AC3F10B2E8AA3E
11B2EDB75212B2E9AD4314B2E8A63716B2F3C15D17B2EFB14218B2F8CE711AB2F0B64C1BB2F0B4461DB2F8C7641DB2F8C7641FB2F7C15A21B2F5BF59
22B2CA7A1E24B2EFAB3825B2DC922B27B2F8C76628B2F7BD512AB2F3AD362BB2F1AD392CB2FAC55C2EB2F4B3422FB2D3862631B2DF912632B3DF942C
33B2FAC05335B2F6B54336B2F3AE3937B2F0A93239B2FAC0523BB2F0A7303CB2F8BA483DB2FCC9613FB2E9A33740B2F0A93341B2FCC86043B2FBC257
44B2FABF5146B2E3972A47B2F5B74849B2F7B94B4AB2F8BB4D4CB2FAC2574DB2F9BF524EB2F9C25950B2F5B64652B2EFAA3853B2F3B24254B2F8BF53
55B2F9C15657B2FCCD6B59B2F6B74759B2F6B7475BB2F9CB6B5DB2F7BF555EB2F9C55E5FB2F9C55F61B2FDD47863B2F3B84C64B2F8C66165B2DD9228
67B3F4B94D68B3F4BA4D69B2DD942A6BB2C4741A6CB2D88C246EB2E69E2C6FB2DB902671B2E29A2C72B2EFB64F73B2F8D07674B2F2BD5676B2EAA839
78B2EAA83879B2E29E317AB2CF84237CB2D78F287DB2E5A3357EB2E5A23680B2D58B2581B2C2751C83B29D470A84B2A24E0D86B2B2631788B2E9AE44
89B2E6AB428AB2E5AA418BB2E8B14C8DB2C67D218EB2D6902690B2D18A2592B2B2651693B2A7571094B2B76B1996B2E1A63E97B2E5B25198B2E8BD64
9AB2E6BA609BB2E5B85C9DB2E7C16C9EB2DEA33B9FB2E0AD4BA1B2E2B55BA2B2D79E3EA4B2D69D3CA5B2D99E36A7B2DBA645A8B2D79C34AAB2BA751E
ABB2D29A39ACB2D29937ADB2BB7922AFB2CD902CB1B2CD902CB2B2D4A54BB4B2D7B15EB5B2D19E40B6B2C98E2DB8B2D09F44B9B2C38626BBB2B6761F
BCB2BC7E22BEB2C58C2CBFB2C38E34C1B2C69132C2B2B57720C3B2AD7020C5B2BE872CC6B2C4953EC8B2C39640C9B2C39D4FCAB2B17721CCB2C0984B
CDB2BB8932CFB2BE984AD0B2BE9B51D2B2AC7625D3B2B38534D5B2B7934BD6B2AE7C28D8B2986019D8B2986019DAB28C5213DCB2864C11DDB280450F
DEB2793E0CE0B2A27426E1B29F6F21E2B2A0772EE4B39F7932E5B29E7A34E6B29C7935E9B28F6520EAB2744311EBB2774812EDB28B6828EEB2876426
F0B27D5B20F1B274521BF3B26A532AF3B26A532AF5B255401AF6B2523B13F8B2543E16FAB2564522FAB2564522FCB2543E17FEB2564623FFB2564523
00B4D5963402B4D6983503B3CD8D3104B4D2933406B3D3943407B3D3953508B3E1AA450AB3E3AE4B0BB3D698360DB3EBBF640EB4EBB8550FB3EBB855
11B4E19D3013B4EBB34C14B4F0B95115B4EEB04117B3ECA93618B3F3C3631AB4F2B6481BB3D88F2D1DB3F2B3431EB3F7C45E1FB4FCD57A21B4EAA639
22B3E6A03424B4FAC96425B3F7BD5227B3D88B2528B4F5B5422AB3E69B2C2AB4F4B3412CB4F5B6452DB3FAC3582FB4FFDD8431B4F6B64332B4E09326
33B4FFDA8235B3F8BC4E36B3EBA12E38B4FCC85F39B3F8BC4C3AB4F8B9473CB4FCC75F3DB4F8B7443FB3C4711940B4D3822041B3F1AF4143B4FDCB66
44B3FDCC6746B4E79C2C47B4E89E2D48B4E49A2E4AB4EEA6314BB4F8BC4D4DB4EA9F2B4EB3F6BB5050B3F8BD4F52B4E2952753B4EEA63254B3D68824
56B3E3992D57B4ECA53459B4F3AF3B5AB3FBC9635BB4F9C45B5CB3F5B8475EB3FCD0705FB3F6BB4E61B3F7BF5562B3F4B84B63B4ECA52F65B3DC9128
66B4F4BB5268B3F4BA4D6AB4E8A53A6BB4E39D316CB3E6A1336EB3EFB1446FB3F3BA5071B3F6C76572B4F3C15E74B3F5C46275B3DA912877B4EBAA39
78B4F2BD5779B3E7A3337BB4CD81207CB3D48A237EB4C87B1E7FB4B3611480B4B7671682B39F4A0B83B39B450985B3B4631586B3B5661687B3BC6E19
89B4E9AE448AB4EAB44E8CB4E7AD448DB3DD992E8EB3D6902690B3C9802091B4BD721B93B3B0621594B3A8581196B4B3661697B3E4B04F98B3E2AA43
9AB4E5B75A9CB4DDA0389DB4E0A9459EB3E3B65B9FB4DDA23AA1B3E3BA63A3B4BE781EA4B4B26A1AA5B3D99E36A7B4E0B760A8B3D3952DAAB3D69C37
ABB3D69D38ADB4C98824AEB4BC781EAFB4D49D3CB0B3D3A042B2B4DCBB6EB4B4D4A347B5B4C88B29B6B3B7751EB7B3CC983DB9B3B8781FBBB3C48828
BCB3C89337BDB3CB9D49BEB4CA9B45C1B3C8963BC2B3B67B27C3B3BE8427C4B3C6953CC6B4CAA85CC7B4C4953FC8B4C1913CCBB4B78027CCB3BB8C39
CDB4A06218CFB3B8842BD0B3B8862DD2B3A76F1ED3B4A56D1ED5B3A36B1CD5B3A36B1CD7B49E661BD9B3996119DAB481440EDBB3955E18DDB3884F12
DEB3935D18E0B39E6F24E1B4A6823CE2B3A37D37E4B4A18040E5B39E7A34E7B49C7C3BE8B3997633E9B3936D2AEBB3865B1AECB38A6320EEB3876425
EFB384642AF1B47C673AF2B36E4E19F4B4594A28F5B4584623F6B4574623F8B457441FF9B4554019FAB3543C14FCB3574623FEB3543E16FFB4564522
00B5DA9D3702B5D4963703B5E0AA4804B5E3AC4606B5E0A53D07B5DC9F3909B5E4AF4C0AB5E5B2500CB5DA9B350DB5E5AA410EB5E8B14C0FB5ECBA58
11B5CE862712B5CC822514B5F1C26315B5E5A23617B5EFB34619B5D58A2719B5D58A271BB5F4BC521DB5F2B74C1EB5F1B03E20B5F3B34221B5EDAB3C
23B5F3B13C23B5F3B13C25B5F5B64426B5F6B94A28B5EFA73229B5DB902A2BB5F0AB382CB5F4B03B2EB5FCCB662FB5FAC35830B5FCC75F32B5CB791C
33B5F7BE5535B5FCC86036B5FAC15437B5FAC45B39B5F9BD4F3AB5FAC1543CB5FBC3583DB5F3AC353EB5F8BA4940B5F4B03B42B5F5B23C43B5F6BC54
44B5EBA43646B5F8BB4D47B5F7B64248B5FDCA634AB5F8BB4A4CB5ECA5344DB5EFA9384EB5F9C05550B5F8BE5251B5DD902653B5C9771B54B5D98B23
55B5CD7B1D57B5D6882258B5E49A2D5AB5F9C1575BB5FAC7605DB5EDA7355EB5F9C45C60B5F3B34360B5F3B34362B5F3B44264B5D88A2366B5DE9327
66B5DE932768B5CD7E1E69B5E196286BB5E79E2C6DB5F3BB516EB5F0B03F6FB5F1B74E71B5EEAD3C72B5F0B34473B5E09A2F75B5E9A33176B5F1BF5C
78B5F4C56479B5F1BB547AB5C1721A7CB5C4761C7DB5C2731B7FB5B2601380B5A5500D81B5A7530E83B5C5791D85B5B6661686B5D58C2588B5D28C2B
89B5EBB54F8AB5E4A4378CB5EAB6528DB5EBBC5C8EB5E9B55290B5E5AC4591B5DA952993B5CE872394B5B1631596B5CE892797B5E2A73E98B5E7B95B
9AB5E5B7599CB5E4B4569DB5E1AD4B9EB5E4B75B9FB5E4B85EA1B5DCA23AA2B5DA9E37A4B5BA731DA5B5DDAA49A7B5DEB054A8B5D8A03CAAB5DAA848
ABB5D8A442ADB5D49F42ADB5D49F42AFB5CF922EB1B5D5A244B2B5D9B35FB3B5D7AB54B4B5D4A54AB6B5B5721DB8B5B5731DB9B5BC7C22BBB5CB9B44
BCB5C88F2FBEB5C79236BFB5C58B2AC0B5C58A28C2B5C89940C3B5C89941C5B5BF872BC6B5C69A45C8B5C08F39C9B4BA8228CAB5AE721FCCB5B0751F
CDB5A96E1CCEB5AD7420D0B59B5E16D1B5A0651AD3B58C4D11D5B585460ED5B585460ED7B5945A16D9B58C5113DAB5915816DBB58C5314DDB497631C
DEB5905B19DFB59C6B21E1B5A88845E2B59E7125E4B59E752CE6B59D7A37E7B5976F29E8B59B7F44EAB5947231EBB58D6727EDB57F561AEEB5856428
EFB5816026F1B5765B29F3B558421AF3B558421AF5B5594928F6B5594A29F8B457441FF9B5574420FBB556411BFCB555411BFDB5533B13FFB5543D15
00B6D3953501B6E1AA4603B7E0A63D05B6DDA13A06B6E2AA4407B7E0A53F09B7D697350AB6D799370CB6E0A53E0DB6E9B7550EB6E5A93F10B6EAB24C
11B6DF9D3413B6E4A33814B7E7A73A15B6EFB74D17B6E5A23619B7EBAB3D19B6C174211BB6D78C261CB6E29B311EB6F2B3411FB6F3B44321B6F3B443
23B6F2AF3C23B7EEAC3D25B6F5B74726B7F5B84A28B7F2B54A29B6E79E2F2BB7F8BE522CB7F0AB3A2EB6FBC75F2FB6FCC96231B7FFD27232B6CA7A1F
33B6F4B13E34B6FCC75F36B7EEA83737B6FAC25639B7FFDD833BB7FFCF6B3CB7F9BA493DB7F9BD4D3FB7F8B74440B6F3AB3342B6F8B94743B6F8BC4F
44B7F7B33D46B6F5B03A47B6F9BE5048B7FBC45A4AB7FFD4744CB6FBC3574DB6FBC45A4FB6F6B64450B7F5B74952B6EEA53153B7F4B54554B7F6B643
56B6F4BD5A57B6F2B44858B6EEA8345AB7FDD47A5CB7FFD97E5DB7FAC65F5EB7FBC9655FB6F1B14261B7F9C45D63B6DB8E2664B7F1AE3965B6E8A130
66B6BB671668B6BB68166AB7EAA4336BB7E89F2C6CB6E49C2E6EB7F6C15B6FB6DB902771B6EFB34A72B6F4BE5673B7E39A2B74B7E0972877B7DA9025
78B6E5A13379B7D78C247AB7D68B247CB7E49E2E7DB7DD95277FB6AD5A1181B6B8691882B6C6791D83B6D68E2784B6B8691986B6B5661688B7DF9A2D
89B6E9B4528AB6D896338CB7E8AF468DB7EBB8558EB7EAB75490B6E4A73C91B7DE9B2E93B6B5681795B7C7802396B6DFA13797B6E5B24F99B6EAC46F
9AB6E1A9449CB6E4B3549DB7DEA53E9EB6E0A9459FB6E8C776A1B6D8992FA2B7E2B65EA4B6B8721FA5B6DAA23DA7B6DBA644A8B6DCAA4BAAB6D4962E
ABB7D79F3BACB6D2942CAEB7D7A547AFB7D1952FB0B7D39C3CB2B6D4A040B4B6C18022B5B6C88B28B6B6C38424B7B7BB7A20B9B7BC7C20BBB6C3882B
BCB7CA9536BDB6C99538BFB7D1B167C0B6CEA757C2B6C49036C3B7B17524C5B6AC6D1CC6B6C59945C8B6BE8930C9B6BD8C37CBB79C5D16CCB69D5E16
CDB6AA6F1DCFB7925212D0B7A66C1CD1B69D6118D3B6955815D4B69E6419D6B69D641AD7B6935916D9B7AC7D2BDAB7AE8437DBB6AD8233DDB7A57423
DEB6A98035E0B6AA8A47E1B6A88743E3B6A27B34E4B69D7328E6B6A0864AE7B69C7D3FE8B699793BEAB795793DEBB6917235ECB6896220EEB7815D1F
F0B67D622DF1B6775E2CF2B6685022F4B657421CF5B6564019F6B657441FF8B6594B2BF9B6594A2AFBB657441FFCB656431EFEB655401AFFB6543D15
00B8DC9F3A01B8E2AB4603B8E4B04D04B7E2AA4406B8D3933307B8D99B3709B8E0A43A0AB7E0A43C0CB7DDA0390DB8D99D3B0EB8EABB5C0FB7EAB654
11B8EBB34A13B8EEBB5914B8D7933116B8E8A73917B8DC973218B8F2BD571AB8E29C311BB8BD6C1A1DB8F1B74C1EB8F6C15A1FB8DF973020B8F5BC50
22B8F9C96724B7E49A2B25B8F4C05D27B8F3B13F28B8F5B7462AB8E9A1312AB7E9A1322DB8FFD77A2DB8FFD77A2FB8FBC45A30B8DD943032B8E9A132
33B7CF802434B7FFD16E36B8FFD27138B8FFD47439B8FCC75F3BB8FFCE6A3CB8FFD06D3DB8F9BA493FB8F4B13E40B8F9BB4941B8FECB6443B8EEA530
44B8F7B44046B8F4B64C47B7FFD16F48B8FABF504AB7FFD4744CB8F9BC4B4DB8EFA7344EB8F9BE4F50B8E49A2E51B8F9BC4D52B7F2AC3754B8F4AF38
55B7F6BA4C57B8F9C15658B8FAC45B59B8F6B8495BB8F6BE555CB8F8C25C5EB8FAC55E60B8F9C55E61B8F8C35C62B8F3B34164B8CE7E1F65B8D98B23
66B8EBA22C68B7D0811F69B8F4B7496BB8E59C2B6CB7DD92296EB8F5C0596FB8F4BF5871B8E29B2E72B8D6892373B8CF812075B8D5882376B7D18521
78B8D98F2579B8CA7C1E7BB8C6781C7CB8D890287DB8D489237EB8B2601380B7A14B0B82B8C0731D83B8E19B2D84B8DD962886B8E7AD4587B8DD992E
88B8E6A6388AB8F0C5698CB7E8AF468DB8E7AB408FB7EBBC5C90B8E3A13191B8E5AA4093B8DE9B2D94B8E1A13495B8DA982F97B8DA972B99B8E4B04D
9AB8DA99309BB8DD9E349DB8E3B2539EB8E7C16B9FB8D49532A1B8E1B153A3B8C78323A3B8C78323A5B8D29839A6B8DCA847A8B7DDAE52A9B8DCAB4D
ABB8D69B34ACB7D2932BAEB8CD8E2AAFB8CE8F29B1B8D8AC54B2B8D6A549B4B8D5AB58B4B8D5AB58B6B89C5411B8B7A66116B9B8BF8126BBB7CC9738
BCB8CC983BBEB8CEA24CBFB8CEA552C0B8C79030C2B8CA9C45C3B8C58F30C4B8C4933BC6B8AA6C1BC8B8B27620C9B8B1761FCAB89F5F17CCB8975713
CDB7A66A1BCEB8A06318D0B89E6118D2B8955815D3B7925413D4B8B88F42D6B8B38533D7B7AA7623D9B8A47022DAB8A97622DCB7A5772BDCB897621D
DFB8A9833BDFB8A9833BE1B8A6833DE3B8A27C35E4B8A38444E6B89D7F41E7B8956A24E9B8977A3EEAB8937336EBB88B621DECB77F5418EEB87C561A
F0B876561EF0B876561EF2B859451EF3B7584723F5B7584622F6B85A4B2AF8B857441EF9B7584724FAB857421CFCB7574521FDB8594B2BFFB8574623
00B9E4AF4B01B9E4B14E03B9DC9F3A04B9D0903206BADB9D3707B9E0A43A09B9D596340AB9DDA13A0BBACE8D310CB9D090320EB9E2A63E10B9ECBA58
11B9E7AC4213B9E9AD4414B9E6A84015B9D38A2716B9E0992D18B9F0B4481AB9E7A2321BB9DE952A1CB9DB912A1EB9F8C8651FB9F9CA6921B9F4B646
23B9F0AD3B24B9D78B2625B9CB7B1E26B9EDA73528BAFDCF6D2AB9E89E2D2AB9E89E2D2CB9FED06D2DB9FFD87B2FBAFCC96130B9F7B64332B9F4AE37
33B9EFA73335B9E5982936B9D5872637B9F3B03E39B9F9BC4C3BB9FFCE6A3BB9FFCE6A3EB9F8B8453EB9F8B84540B9F7B54141B9F9BD4F43BAF0A933
44B9F7B64446B9EEA93A47BAFAC35C49B9FBC2554AB9FECC674CB9FAC0544DBAFCC75F4EB9F9BD4D50B9F4B13D51BAE69D2F53B9F5BA4F54B9F0A934
55B9ECA73757B9EEA52E58B9E9A23259BAF1AC385BB9F8C0555DB9F4B03B5EB9F8C15660B9F2AE3961BAF4B44162B9F5BC5264B9DD902665B9E89F2D
67B9DC912868B9EEAE4169B9F5BA4C6BB9F0AF3E6CB9F3B84B6DB9F3B84B6FB9E1992F70B9EBA42F72B9DA8E2573BAC2721A75BADB902676B9DE9427
77B9C6771C79B9BB6A177AB9C5761C7CB9D98F257DB9D489247FBAD3882380B9B9691782B9E6A63C83B9DE962984B9CA7E1F86BAD8902788BAECB650
88B9EAB1478AB9ECB8548BB9EBB7538DBAE4A2328FB9EBBB5A90B9E2A13492B9E8B24E92B9E8B24E95B9CA832496B9D28E2997B9DD9A2D98B9E2A73E
9AB9DB9A2F9BB9DD9F349CBAE3AF4C9EB9E6BB62A0B9E3B457A1B9E4BB63A3B9C78326A4B9BE771DA6B9DCA847A7B9DFB156A8B9DFB35AAABADAA543
ABB9D1922BACB9D49A37AEB9D49932AFB9D19735B1BAD49D3AB2B9DAB35FB3B9D7AA50B5B9CA8D2AB6B9CB9233B7B9CF9A3CB9B9C4892DBBBACB9331
BCB9CC983ABDB9CD9C40BFB9CFA653C1B9CA9B43C2B9CCA656C3BAC6963FC4B9C0882DC6B9A7681AC8B9A56619C9B9A26318CAB98E4B0FCBB99C5D16
CDB99A5B15CEBA965614D0B99B5D16D1B9A66C1CD3BAB9944CD5B9B28332D5B9B28332D7B9A36D20D9B9A46E1EDAB9A36E1EDBBAAF873CDDB9AD8840
DEB9AA8237E0B9A78037E1B9A78643E3B9A07A34E4BAA68F56E6B9997029E7BA9C7F41E8B9946921EAB9906C2AEBB98B621FECB9825A1CEEB96D4312
EFB97F622CF1B9644B1EF2B95B4E2EF4B957431CF5B9553D14F6B9553E15F7B9584520F9B9584723FBB957431DFCB9564019FEB9594B2BFFBA574520
00BBD1923302BBE2A73D03BBE1A53B04BBDA9C3705BAE0A43B07BBD6973509BBCE8D310ABBD292330BBBCE8D310DBBDA9C370EBAD2923310BBEAB754
11BBEEC16212BBEBB24A14BAC5792215BADC962C17BAD7902D18BBDF9A311ABAD288281BBAE5A1361DBAF7C45F1EBBF2B4441FBBEEA93520BBF9CA67
22BBECA73624BBF4B54625BAB9641627BBD3852328BBFAC65F2ABBFBC8612BBAF9BF522CBAFBC65D2EBBF9C0542FBBFAC25731BAF9BC4D32BAFBC45A
34BBFFD06D35BADC8F2836BBF8B84538BBE79D2F39BBF1A9333ABBD98A233CBBF0A9343DBBFFD06D3EBBEEA93A40BBF7C05B42BAD4842143BBE2962A
45BBD5852146BAEFA62F48BBFFD47449BBFCC55B4ABBFABF514CBAFBC1554DBAFCC75F4EBAFAC2554FBBF3AD3751BBFAC25653BBD0812454BBECA431
55BBCC7B1D57BAEA9F2B58BADD8F255ABAE79D2E5BBBF3B74D5CBBDE91255EBBE69C2D5FBBF3B03A61BBEEA73462BAECA73764BBECA43065BADA8D24
67BBDF942968BBEFAB3669BAF0AB366BBAF7C5626CBBF2B5496EBBE59C2B6FBAEBA42F70BBE8A33472BBD0822074BBD0832175BBE49D2D77BBE09728
78BBD5892379BBBC6A177BBAD98F257CBBC97C1E7EBBE9A4307FBBEDB24780BAE8AC4681BAE4A03283BBCD812185BBEFBC5886BBEDB75187BAE9B24D
89BBE8AA3D8ABAE9AD428CBADC96288DBAE4A2328FBBE5AE4A8FBBE5AE4A92BBE1A64193BBE3A83F94BAE3A94296BBBF751D97BBE2A63B98BAE7B95B
9ABBDA9A319BBBE2AE4B9CBBE3AE4B9EBAE8C470A0BBE9CA7CA1BBE6BF69A3BBE2B55AA4BBD6962EA6BBE4C16FA7BBDDA948A8BBDDAE51AABBD8A03C
ABBADCAE52ADBBD69E3AAEBAD9A94CAFBBC88725B0BACD8E28B2BBD9B15CB4BBD7AB54B5BBD7AE59B6BBD3A347B7BBD4A74FBABBD3AA57BBBBCF9E42
BCBBCFA149BDBAC28527BFBACB9E47C0BBCCA14CC2BBCBA14DC3BBBF8528C5BAB4771FC6BBAF711DC7BBB0721EC9BBA26218CBBBA26419CCBB965613
CDBA85410BCEBB9E6118D0BAAD7521D2BBB27D27D3BAB9944CD4BBB78B3AD5BBA77120D7BBAC7824D9BBAD7B27DABBB1893EDBBBB7A167DDBBAC843A
DEBBAF9455E0BAA78542E1BAA47B30E2BBA37E36E4BBA4884CE5BAA18547E7BB9C7F42E8BA997B3DEABB917032EBBA8A6320ECBB88662AEEBB7F5E23
EFBB785921F1BB5C4F2FF2BB5A4B28F3BB5A4B29F5BA5B4E2EF6BB5B4E2EF8BA553D15FABB553D14FBBA584724FCBA584521FDBA564018FFBA574520
00BCE2A73D01BCE1A53C02BCDA9C3704BCDA9E3A06BCD08F3207BCCE8D3109BCCE8D310ABCD08F320BBCDA9C370DBCCD8B300EBCC07C2A10BCE9B652
12BCECB65013BCD8963314BCEBAF4316BCEDB04217BCF1BC5518BCE8A83E1ABCD489261BBCDD952D1DBCF7C6631EBCF2B3431FBCF0AF3F21BCFFE696
22BCF5BB4F24BCF1AF3E25BCF6BC5126BCD0822328BCF3AF3A29BCF1AF3D2BBCF7B9492CBCF3AD372DBCF5B33E2FBCFBC65D30BCF9BD4E32BCF4B03B
33BCE4992C35BCFBC35736BCFBC35738BCFBC05339BCFAC0523BBCD485243CBCE99E2B3DBCEFA52E3EBCF5AF3740BCF3B14141BCF0AA3643BCE19327
44BCD6852146BCF1AA3347BCE69C2F48BCEBA2324ABCFAC0524BBCFAC55E4DBCEFA7324EBCF3AE3A50BCF0A83451BCF3AE3953BCCF7E2054BCDF9226
56BCE89C2A57BCD6862158BCF1A83059BCE99E2A5BBCC8761B5DBCDC90285EBCF4B95060BCD5862161BCCD7C1E63BCEFA73164BCE4992865BCDF9428
67BCECA53068BCEFA83169BCF8C6626BBCDA8D246CBCDF94276EBCE69F306FBCF0AF3F71BCEAA73872BCDF952974BCCC7E1E75BCE49B2B76BCCC7E1E
78BCC7781C79BCCC7F1F7ABCCE82237CBCBE6E197DBCD489237FBCECAF4280BCF3C56582BCE09B2E83BCE29C2C85BCEFBE5B86BCEDB95688BCEDBA56
89BCECB7518ABCE6A73A8CBCEDBB5A8DBCEAB44D8FBCE6B04E90BCE7B24E92BCE2A73F92BCE2A73F94BCE4AB4396BCBA701E97BCE4AB4499BCE6B658
9ABCE2A9429BBCE2A9429DBCE5B95D9EBCE6BB62A0BCE9CA7AA1BCE5BC64A3BCDEA742A3BCDEA742A5BCD29330A7BCDDAB4CA8BCDFB45BAABCD9A13D
ABBCDBA94BACBCDBAA4DAEBCD9A94DAFBCD19531B0BCD09531B2BCDDBD70B4BCD5A448B5BCD39F40B6BCCF9632B8BCD3A750B9BCCE9736BBBCD5B264
BCBCCE9E44BDBCCA9639BFBCCDA048C0BCD0AB5BC1BCCDA451C3BCB77B23C4BCC38E33C6BCAA6B1BC7BCB57920C9BCA86A1BCBBCA46619CCBCA36619
CDBC8B480ECFBCBE9545D0BCBA8A33D1BCBB903FD3BCAA7320D4BCB88E3FD5BCB58735D7BCB18331D8BCAE7E2DDABCAC7F30DBBCAC7F31DDBCAC853A
DEBCAE9150E0BCA4792DE1BC996921E2BCA78C4FE4BCA4894DE5BCA08244E7BC997735E8BC957332E9BC916A26EBBC8B6829EDBC825E20EEBC7E5E25
EFBC755D2DF1BC5A4824F2BC5B4B28F4BC5A4A28F5BC5A4B28F7BC57411AF8BC5B4E2EF9BC5B4E2FFBBC553D14FCBC553D14FEBC5A4B2AFFBC594926
00BEDB9F3B02BED08F3203BDD4943304BDD08F3206BED0903207BED7993508BED190320ABEC3802C0CBDC17D2A0CBDC17D2A0FBDC8862E10BDD89A39
11BDECBD5D13BED9963114BDE4A23615BED9953117BDF0B95019BDD186251ABDC1731E1BBDEDAB3A1CBDF4BE561EBDFBD47920BEF2B44520BDF5BB4F
22BEFCD27424BDF5BD5625BEFDD47826BEF9C76427BDE89F2E2ABEE1972C2BBDEAA12E2DBDF8BD4F2EBEF9C0542FBEFDCE6E30BEF4B03A32BDF9BC4B
33BDF8B94735BDFAC76136BDF9BB4B37BEFBC55C39BDF8B9493ABEFFD16F3CBDDE92293DBEF7B7473EBEE2982E40BECA771C42BDDD8F2543BDECA331
45BEFAC05446BDECA12C48BEF2AA3348BEF2AA334ABEF7B9494BBDFECB644DBDF6B23D4FBDD686224FBEE89D2A51BDF0B34C53BDECA93D54BDBA6415
56BEECA43357BEE69A2959BEE79D2E5ABDD384205BBEE195275DBDC471195EBED688245FBED2822061BECE7D1E62BDEFAE3F64BDDF932666BEF4B341
67BDF7BF5468BED98C2469BDEAA22E6ABECE7F1F6CBDE59C2A6EBEDE94286FBDD68A2470BED1832172BED5882273BECC7E1F75BECC7E1E76BEDF9629
77BDC97B1D79BDD78C247ABDBB6A177CBDDF982E7EBEECB1457FBEEAAB3E81BDE5A43982BDE9AE4683BDD9912884BDE59F2D86BEF3CB7087BDEEBB57
89BEDA942B8ABEE29D2C8CBDEBB54F8DBDE9B0488FBDE7AA3F90BDEDC06391BEE7AE4693BDECC36994BDE0A13596BDCB842597BEDFA43F98BEDB992F
9ABDE3AC469BBED7942B9DBDE5B85B9EBDEBCB7BA0BDE6BE67A1BDE3B65BA2BEE6C26FA4BEE2BA64A5BDCA8624A6BDD9A64CA8BDDBA542A9BDDEB258
ABBEDDB157ACBDD79E3AAEBED69D39B0BED09128B1BDD49F40B2BEDDBC6DB3BED39B37B5BDD4A346B6BDCF9530B8BDD1A044B9BED5AE5BBBBDD5B162
BCBECC983ABDBECD9A3DBFBECA9537C1BDCA9B42C2BECA9B42C3BEC69439C4BDC89B46C6BDB0721DC8BDA05F17C9BD9E5E16CBBDB27720CCBD945312
CDBEBC8B34CFBEB9862DD0BDBB8C36D1BEBB9141D3BDB68835D4BEB4822BD6BDB58A3BD7BDB58F43D9BDB08A41DABDA97929DBBDAC8338DDBDAD883F
DFBDA88137E0BEA57B2FE1BDAA8E51E2BDA4813CE4BDA28444E5BEA1884EE6BD9C7B3BE8BE8E6523EABE8D6826EBBD896220EDBD826227EEBD77551B
EFBE604A20F1BE5A461FF2BE5A4722F4BE594620F5BD5B4D2DF6BE5B4D2CF8BE5A4B28F9BD574019FBBE574119FCBE5B4E2EFEBD553C14FFBD57421C
00BFCF8F3101BFCE8D3103BFCD8C3104BFD0903206BFD0903207BFCE8D3108BFC6832D0ABFC8852E0BBFC6832D0DBFCD8C300EBFCD8C3010BFD79735
12BFEBB95713BFE9B14A14BFEAB14715BFE7A93F17BFF2C46618BFF1BB541ABFDD952C1BBFDA922D1CBFF7C9691EBFF2B6471FBFF6C25B21BFF2B446
22BFFBCD6D23BFFAC96525BFF9C65F27BFEAA23027BFEAA23029BFE89E2D2BBFF3B03C2CBFFAC8642EBFFAC2562FBFF6B43F31BFF7B74432BFF6B748
34BFFAC25635BFF7B74736BFF2B04137BFC8751C39BFFDC9613BBFFDCA623CBFFFD26F3DBEF7B7473FBFECA23040BFF3AE3B42BFE3972A43BFE29528
44BFEFA83546BFF3B03F47BEF0A83349BFF2AC374ABFF8BA4B4CBFE39A304DBEE69B2C4FBFE89C2B50BFF4B13C51BFF1AA3653BFF0A62F54BFF3AD37
56BFF9BF5157BFF6B74858BEEFAA3A5ABFF8BE525BBFF1B2455CBFE4992B5EBFF1AC385FBFF3AE3760BFE79D2C63BFE2972964BFD7892365BFE49A2B
67BFECA73668BFDE92266ABFD384216BBFE399296DBFE0962A6EBFEEAC3B6FBFE9A12E70BFD0822072BFE0962873BFD68A2375BFC8791C76BFD08320
78BFD2852179BFBC6B177BBFCC81247CBFEEB1427EBFEDB0427FBFF2BF5A81BFC87B1E82BFE39C2B83BFEAA93885BFEDB34A86BFF1C56687BFE5A539
89BFE5A63A8ABFEDB9558CBFEEBF608DBFE9B0478FBFE9B24C90BFE5A83B91BFE8B24B93BFE4A84094BFCF872495BFE2A13397BFD8962E98BFD28D27
9ABFD99C399BBFE1A63C9DBFE0A43B9EBEE8C36E9FBFE1AA45A1BFE6BF69A3BFE0AE4DA4BFDFB157A5BFCC8927A7BFDCA845A8BFDDAA4BA9BFDAA33F
ABBFD89F3BACBED7A03CAEBFDAAD53AFBFC28023B1BFC18024B2BFD8AA50B3BFD6A74CB5BED5A54AB7BFCF9736B8BFD1A043BABFD1A34ABBBFD2A854
BCBFD6B76CBDBFD3AF60BFBFD1AE5FC0BFD1B064C2BECA9B42C3BFB97E25C5BFAE701CC6BFA76719C8BFB77B21C9BFBA8023CABFB27720CCBFBD882C
CDBFBC8A32CFBFBF994BD0BFBC8E3BD2BFB17B23D3BFBA9142D4BFBA954AD6BFB48735D7BFB38838D9BFAD8134DABFB18D43DCBFAD853ADDBFA98034
DFBFAB8B48E0BFA88642E1BFA78643E3BFA2803DE4BFA3894DE6BF98712BE7BF96702BE8BF977B40EABF8C6827EBBF8B6D33EDBF7F6530EEBF694C1A
F0BF614B21F1BF5E471EF2BF5A441BF4BF5A4823F5BF59461FF6BF594620F8BF5C4E2DF9BF5B4D2CFBBF5A4A28FCBF59451FFEBF5B4D2EFFBF5B4F2F
00C0D2923301C0CE8D3103C1D1913204C1CA882F05C0CF8F3107C1C8862E09C1CA882F0AC1CC8A300BC0CB892F0DC0C8862E0EC1D899360FC0D29133
11C0CB892F12C0E7B35014C0E8AC4116C0D48E2C16C0D48E2C18C1BE711F1AC0D58D2B1BC0E49D2E1CC0E8A73C1EC1E19B321FC0ECA93921C0F5BD52
22C1F3B44424C0F8C15825C1F6BC5026C0FFDC8428C0F3B54629C0F1AD392AC1EEA7332CC0FDCD692EC0F8BD4E2FC0F4B23D31C0F9BE4F32C0FDCC67
34C0FECC6634C1FDC96136C0F9BC4C38C0B9641839C1CE7F243AC1F5B4413BC1FFD3713DC1F9BA493EC0FABF5040C1FABC4C42C1DD8F2643C0CF7D1E
44C1E79C2B46C0CC791C47C0C36F1849C0E2962C4AC0FCC65C4CC0F6BC524DC0E296284FC1F8B94750C0F5AF3852C0EEA93852C0EEA93854C0F5B442
55C0F9BD4F57C1F8BA4959C0F8BB4C59C0F8BB4C5BC1F2AD385DC1F9C0535EC0E89F2F5FC0E69D2E61C0EFA83262C0E1972C64C0ECA42F65C1F6B94A
67C0F8C56068C0EAA12D6AC0D486216BC1CF801F6CC1DE93286DC0E3992A6FC0DE932771C0E79F2C72C0ECA63174C0E8A02C75C1DC922777C1D58A25
78C0CA7C1E79C0BC6B177BC1D9912C7CC0EEB0417EC0F6CD717EC0F6CD7180C0F1C26482C1EBAB3B83C0DD972D85C0EEB85286C1EAAC3F88C1ECB854
88C0EAAE438AC0E5A4348CC0EAB24A8DC0E19F328FC1E9B34C90C0EDC26692C1EDC36993C0DA993195C0DFA54295C0DFA54297C1D28B2598C1D58F26
9AC0E9BF669BC1E7BB5F9DC1E0A73F9EC0E8C0699FC1EACA7AA1C0E7C370A2C1E2B253A4C0DFB156A5C0B66D1AA7C1E2BB65A8C1E0B65EAAC1D79D39
ABC0D69932ACC1DCAD51AEC1DDB661AFC0CC8B26B1C0D8A84DB2C0D39B39B3C0D49F3EB5C0D09530B6C0CF9837B8C0D2A349BAC1D7B568BAC0D1A147
BCC1D2A854BEC0D1AC5BBFC0D1AC5DC0C0D1AF63C2C0CEA858C3C0C2892AC5C0B3751FC6C0AF711DC7C0B27621C9C0B98127CAC0BB8831CCC1B57D24
CDC0BD8E38CFC0BF9646D0C0B47E26D1C1B98A34D3C0B88B38D5C0B8944AD5C0B8944AD7C0A36F23D8C0B4914CDAC0AD8133DBC1AF8940DDC0AA8033
DFC0AA8742E0C0A68038E1C0A88C4CE2C0A68747E4C1A3894EE6C098712BE7C1936A24E8C096783BEAC18C6C30EBC1856327ECC078531BEEC0614315
F0C0634C21F1C1634A1CF2C0604B22F4C05A441CF5C05A4620F7C059451EF8C15A4925F9C159461FFBC15A4A26FCC05A4B28FEC059451FFFC057411A
00C1D1903201C2D3933303C2C4812C04C1CA882F06C1C7842D07C2CB892F08C2CE8D310AC2CF8E310CC2D899360DC2D595340FC1D08F3110C2E8B858
11C2E8B55312C2E7B14D14C1D2903416C1D7923017C2DD972E19C2DE982D1AC2D8912B1BC2DB932B1CC2ECAE411EC1E19B321FC2ECA63320C1F5BF57
22C2F7C35C23C1F2B34425C2FBCC6A27C2F4B54328C2F4B44229C2E9A0302BC1EBA3312CC1F6B8492EC1F2AD382FC2F9BE5030C2FDCC6632C1ECA330
33C2F7B54034C1FDC96136C2FFD27038C2FFD16E39C2F9C4603AC2CA771C3CC2FFD3723EC1FCC55A3FC2F8B94840C1FABC4C42C2E6992943C1DC8D24
45C2F2AA3445C2F2AA3447C2DC8E2649C2DC8D244AC2E89B294CC2FFD4734DC2FFD4734FC2EBA43650C2F9BC4C52C2EBA12D52C2EBA12D54C2FCC861
55C2FCC55C57C1F8BA4958C2FAC25759C2FAC1555BC2FAC2565CC1FCC9625EC2F1AC365FC1F1AC3961C2FAC76062C2F7BB4D64C2FBC96465C2F3B03C
67C2EBA53468C1D587236AC2CD7D1E6BC2D284216DC2DC90266DC2DC90266FC2CF801F71C2E49B2A72C2CD7E1F73C2E79F2E75C2E69E2C76C2CF8120
78C2D386227AC2A8520E7AC2A8520E7CC2F1BB537DC2F7CE737FC2EDB44C80C1E8A83D82C2ECAE3F83C2EDB24785C2D68E2686C2ECB14787C2EAAB3C
89C2C87D1F8BC2EEC2668BC2EEC2668DC2EDBD5C8FC2E8AC4190C2E09B2B92C2E5A83B93C2E8BA5D94C2E1A13596C2E3B15497C2DB992E98C2E0A238
9AC2ECC8759BC2E8BB5F9CC1E4B1509EC1E4B659A0C1E3B355A1C2E1AF4EA2C2E3B457A3C2E5C06BA6C1DBA748A7C2E0B256A8C2DFB155A9C2DDAB4C
ABC1DBA94AADC1D6A140ADC2DBAB4EB0C2CE8F2BB1C2D39A35B2C2D59F3EB3C1D19937B5C2CE922EB6C2C88A27B8C2D7B362B9C2DABF77BAC2D3A852
BCC2D1A752BDC2CC983BBFC2D0A856C0C2CEA450C2C2CBA04BC3C1C58F32C5C2B67A23C6C2B27621C7C2B57A25C9C2C18E33CAC2B57D27CCC1B57D24
CDC1B8832ACEC2C09A4BD0C2BC9547D1C2BE9A4FD3C2B68938D4C2B4842FD5C2B2812ED7C1A87320D8C2AF8130DAC2B39451DCC2B0904CDCC2B0904C
DEC2A98238E0C2A88845E1C2A68541E2C2A48341E4C29F7D3BE5C19E7E3EE7C2967433E8C1936F2CEAC2896626EBC285672FECC2785A24EEC1634516
EFC15F4114F1C25E3F14F2C25F4215F3C2634A1DF5C260491DF6C25F4A20F8C25A451EF9C25A4721FBC2594620FCC25A4722FEC15A4B29FFC25B4D2B
00C3CE8D3102C3C7842D03C3C9872E05C3CC8A3006C4CA882F07C3CD8C3009C3D697350AC3D697340BC3D494340DC3CD8C320FC4E7B5530FC3E7B34F
11C3EABB5D13C3E8B55314C4CB893116C4DC993217C3D48E2E18C3EBB0451AC4E7A63B1BC3EEB1451CC3EFB5491EC3DE962B1FC3F2B84F21C3F6C058
22C3F6C15923C3F3B54525C3FBCD6C26C3F2B13E28C3F3B13F29C3FBCA662BC3FED2722DC3E2962A2EC3F4B3432FC3FBC55B31C3F9C25932C3F2AA32
33C3F7BB4E34C3FBC76136C3FFDC8037C3FFDC8039C3FFD87A3BC3F6C05D3CC3FFD16F3DC3E49A2E3FC3EFA52D40C3FBC25542C3E89D2C43C3F7B33D
44C4FFDB7F45C3F8BB4C47C3E3962849C3B760134AC3CA771C4CC3F0AA384DC3F7B8474EC3F6B13950C4FFD47351C3FCC55B53C4F9BD4E54C3F1AB38
56C3FFDF8657C3FFD97D59C3F8BC4C5AC3F7B9475CC3F0AB375DC3FCC8625EC3FFD87B5FC3F6BB4E61C3F8C05563C3F0AE3F64C3F6BB4C65C3F5B645
66C4FFDF8968C3EEA9376AC3EDA5306AC3EDA5306CC3F0B3486EC3DE93266FC3DD922770C3D4862272C3DB902574C3D4872275C3D98E2576C3C8781C
78C3BE6D187AC3A8520E7AC4BA68167CC4F7CD707DC3F3C05C7FC4EEB14480C3EEB24682C3EAA83683C3EAAA3D84C4D7902B86C3E6A23087C3E7A739
88C4EBB1478AC3E5A5398CC3E2A2388DC4ECB8548FC3E5A73B90C3E7AA3E91C4EBB95893C3E2A63F94C3C87E1F95C3E2A23497C3E5B04D98C3E5AE47
9AC3E5B2509CC3E8BE659DC3E4B04E9EC3E4B251A0C3E2B050A1C3E6BE67A2C3E2B355A4C3C07A20A5C3BB731CA6C3B1681AA9C3E2BC69AAC3D69A33
ABC3DEB45CACC3DCAE53AEC3CE912FAFC3D7A648B1C4D39933B2C3D7A94EB4C3D9B360B5C3C48526B6C3CE922EB7C4D09733BAC3D5B161BBC3D09F44
BCC3CE9C40BEC3CEA047BFC3CEA14AC0C3CDA24DC2C3BB7F25C4C3C99E4CC5C3C28A2CC6C4C38E31C7C3CAA659C9C3C0892BCBC3BD892ECCC3B47C25
CDC4C09543CEC3B7842ED0C3BB8F3ED2C3B78630D3C3BA9347D4C3B07C28D5C3AD7B2AD7C3AF8337D9C3B69856DAC3B2904ADBC3B08E48DDC4AC8841
DEC3A87D31E0C3A98A49E1C3A5823DE3C3A3874AE4C39F7E3CE5C39D7F40E7C3987B40E8C3927235EAC3866323EBC37F6026EDC36F582BEEC36E582C
EFC36E5B31F1C3674A19F2C35F4114F3C3604215F5C3634C20F6C362491DF8C461491CF9C35B451CFAC35A461FFCC35A4823FDC359461FFFC35A4A26
00C5C6832D02C5CB892F03C4CD8B3005C4CD8C3006C5D1903207C5D99A3608C4D392330AC4CB892F0BC5E9B9590DC5E6B04A0EC4E3AA430FC5EBC166
11C4E9BA5B12C5D99A3614C5CC8A3015C5E1A23717C4E7AD4918C4E19F351AC5ECAE401BC5E39F321CC4ECAA381EC4EFB03E1FC4E5A03321C4F0AD39
22C4F7C56024C5FACC6B25C5EFAE3F27C5F8C35A28C4F4B34029C5FBC9642BC5F2B2422CC5C778232EC4E9A2322FC5E3982B30C5F5B44332C4F0A730
34C4E79D2F35C5EEA53236C5DA8B2437C5EDA43039C5F9BB493AC5FABE4E3CC5F6B1393DC4ECA02C3FC5FFCE6940C5FFD47341C5FCC45843C5FCC356
44C5FECD6746C5F9BB4A47C5FDC86048C5FBC1544AC4B65F124BC4B962134DC4E79E314FC5EEA42D4FC5EEA42D51C5F2B24552C5EEA42E54C5EFA835
56C5F9C05557C4F8BD4E58C5FBC55D5AC5D98B235BC5F2AE395DC5DC8F255EC4EEA8365FC5F1AC3961C4F9C15662C5F6B84764C5F4B64566C4FFDF89
67C4F6BE5568C5F6BA4D6AC5EDA7326BC4EEA6306CC5E49A296EC5F1B8526FC4D2832070C5D78A2472C4CF801F73C5DC912674C5ECA93876C5B66314
78C5B35F1379C5BA68167AC5B9691B7CC5F6CB6C7DC5F1B84F7FC5EDAD3D80C5DB922882C4D3882383C4DC962C85C5E8AE4886C4ECB24787C5E3A43A
89C5E6A5378AC4E8A7368CC4EBB34B8DC5ECB8548EC4DF9A2C90C5ECBD5D91C4EBB95893C5CE862294C4D38D2896C5E2A74097C4E7B55299C4E6B351
9AC5E5B14E9CC5E2AB459DC5E0A53C9EC4E5B659A0C5E5BA5FA1C5E7C36FA2C4D89D3AA4C5DB9E34A5C5DBA13CA7C5E4BF6BA8C5E0B65DAAC4CF8E28
ABC4D9A340ACC4D89F3AADC5DFB966AFC4D39731B1C4D39933B2C5DBB460B4C4D29935B5C5CE9433B6C5D29C3BB8C5D4A64EB9C5D19F42BBC4D4AD5B
BCC4CF9F45BEC4D1A957BFC4CA9638C1C4C3892AC2C4C58E2FC3C4CCA453C5C5C0882CC6C5B67D27C7C5C49238C9C5C59B49CAC4C08E34CBC4BA852C
CDC4C09543CFC4BF9748D0C5B98731D2C4BB9345D3C5A46C20D4C5905414D6C5A26D22D7C5B3893BD8C5B5934CDAC4AC7E2EDBC4B39756DCC4B19656
DEC4A88035E0C5A88948E1C5A48341E3C4A38649E4C59E8042E5C59B7B3BE7C4917032E8C58F6F32EAC57E5E24EBC47A683CEDC575643AEEC5746137
EFC5725D32F0C5705A2EF2C56E5A2FF4C45F4114F5C4614415F6C463481AF8C461491CF9C4604B22FAC560481BFCC55D461CFDC55A441CFFC4594620
00C6CA882F01C6CD8B3002C6C8852E05C6D7983505C6D7983507C6C8852E09C6E5B2510AC6E7B24E0BC6E5AC440DC6ECC3690EC6E8B65510C6D89935
11C6CF8D3113C6DA9B3614C6E0A33916C6CF8B2E17C6E2A33A18C6ECBA5B1AC6ECB1471BC6ECAD3C1DC6E39F331EC6ECAA3820C6EFAD3A21C6F1B343
22C6F8C86524C6EDA83525C6EEA83227C6EAA63728C6F7BC4F2AC6F9C35A2BC6F5BA4D2CC6F1B2442DC6DA8D272FC6E9A13131C6F8BA4A32C6FAC052
33C6F9BE5035C6E4982936C6E69A2A38C6F8BA4B39C6F5B13C3AC6F5B03A3CC6F8BB4C3DC6F8B7433EC6DB902D40C6F8B94742C6FBC05143C6FCC357
44C6FCC35845C6FCC55B47C6FDC96048C6F9BB4A4AC6F5AF384CC6E8A0324DC6BE68164EC6CD7B1D50C6C5711951C6C8751B52C6E1942754C6FDC962
55C6F6B33E57C6FDCA6358C6F7B54159C6FBC65D5BC6D98D285CC6EDA5325EC6F3AF3B5FC6ECA32E61C6E8A33862C6FAC55D64C6F6B74665C6F9C45B
67C6FFDF8968C6FED77B69C6F1AC356BC6DC8F256CC6E297286EC6F0AF3D6FC6F1AF3C70C6D3852172C6DD922673C6D88C2475C6CC7D1E76C6BA6716
78C6BC6B1779C6E198297BC6F0B3457CC6F2BD557DC6F0B8517FC6E6A23380C6DD942881C6DA912883C6E9A83985C6EFB95286C6EFBA5487C6EDB54D
89C6EFBE5D8BC6F0C5698CC6EAB0458DC6EDBA588FC6EAB44D90C6F2CF7C91C6EEC56B92C6E0A03494C6E9B75595C6E6AD4597C6E5AB4399C6EABF65
9AC6E1A8419BC6DA992F9DC6E2AA439EC6E1A943A0C6EDD68EA1C6E4B960A2C6BE751DA4C6DCA037A5C6CA8625A7C6E3BC66A8C6DEAD4EA9C6DAA23D
ABC6D79C35ADC6DDB45DAEC6CF922FAFC6DBB058B1C6D7A547B2C6D5A140B4C6D4A041B5C6D5A54AB6C6D29F3FB8C6D2A247B9C6CF9B3DBBC6CD9533
BCC6C88F2FBDC6CC9739BFC6D0AB5AC0C6CFA856C1C6B1721FC3C6C79337C5C6C38D2FC6C6C08728C8C6C08E37C9C6C49948CAC6C6A154CCC6BC862A
CDC6BD8A31CFC6C3A662D0C6BB8D38D1C6BD9A4FD3C6905313D4C6A87222D6C6B69247D7C6B6934AD9C6AF8232DAC6AD802FDCC6AB8236DDC6A98035
DEC6AC8E4DE0C6A47D35E1C6A78C4FE3C69E7934E4C6A28D57E6C697783BE6C697783BE8C68C692AEAC67A6537EBC67A6940EDC677653CEEC676653C
F0C6735F33F1C6715C30F2C66F5729F4C66E5B31F5C66B5427F7C65F4114F8C65F4114F9C65F4215FAC6634A1EFCC660481CFDC65F4920FFC65A441D
00C7CC8A3001C7CE8D3103C8CF8E3104C7D6963406C7C7852F07C8E8B65408C8E6AF490AC7E7B4510BC8E7B4520DC8D899350EC7DD9F3810C8DA9B36
11C7D1903213C7DB9D3714C7D7973515C7CA872F16C7E0A33C18C7ECB7521AC8E6AA421BC8EAAD421DC7F1BA511EC7E7A3341FC8E9A53521C8E49E31
22C7EFAB3824C8F3B64825C7E1982D26C7ECA83828C8F5BB502AC7F3B4442BC8F2AE3B2CC8FCCC692DC8F3AF3A2FC7E59A2A30C8E99F2C32C8F7BB4F
33C8F8BB4B35C8F9BB4B36C7DC8F2737C7E2962939C7F8BB4C3AC8E69A2A3CC7FABF513DC7FABF523EC8F0AA3741C8F8B74241C7F8B74343C7F4B342
44C7ECA33046C8F1A93348C7F8B74249C8F8B9474AC8FFCE694CC7E598284DC8CF7D1E4EC7BB651450C8C7741A51C8BB651453C8D4842054C7F7B644
56C8FDC96257C8FFE48E58C7FDCA6359C8FFD2715BC7FBC45B5DC7FCCA645EC7DB8D245FC7E89E2C61C7E3982B62C7EBA22E63C7F1AD3A65C8F6BA4D
66C8F7BD4F68C8E3992C6AC8DB8F266BC8E59B2A6DC8F0AC386EC7E8A13170C7DD922670C7DD922672C7DE932773C8E59E2E75C7DF942776C7B86515
78C7ECAD4179C8F7CB6E7BC8F3C15D7CC7F2BD557EC8F2BE587FC8F1BB5480C8F7D17882C7D88F2783C8E6A33484C8EDB14586C7EEB95387C7EFBD5A
89C7EAAC3F8AC8EAB0458CC8F0C66B8DC7EEC1628EC8ECB9558FC7E8AE4591C7EDC16593C8DA962C94C8DA952B96C7E4A93F97C8E5AD4698C8E8B758
9AC7E2A73E9BC8E8BC609DC8E8BE649EC7E3B04E9FC8E0A740A1C8C1791FA3C8DEA844A4C8DDA540A5C7D5952EA6C7DCA643A8C8DBA33EA9C8E0B55C
ABC8DAA442ADC8D49831AEC8D69D37AFC8D7A240B1C7D39831B2C7D5A141B3C7D29C3CB5C8CA8E2DB6C7CE912BB8C7CE9633B9C8D1A147BAC7CD9431
BCC7CA902DBEC8CC983BBFC8C9902EC0C8C18525C2C8C38928C3C7CCA554C4C7CA9F4AC6C8C5953BC8C7B27824C9C7C08F37CAC7BC862BCBC8BE8C36
CDC8BF9340CFC7BD9341D0C7B68634D2C8B6832CD3C7B48431D4C7AF7A25D5C7B7934BD7C8AC7824D9C7B3934EDAC7B39552DBC8AF8C45DCC7AB8338
DEC895621BE0C7A5823CE1C7A37F3AE2C7A07E3AE4C79D7F41E5C79A7E42E7C78C631FE8C8866A34EAC77A6435EBC7786131ECC8796334EEC777653B
EFC8776337F1C7746137F3C8736035F3C7715C31F5C76F5C32F6C86E5628F8C86D592EF9C7604114FAC8614215FCC8604315FEC7614A20FFC75F4A21
00C9D8993501C9D4943403C9D3943604C9E6B35205C9E6B24E07C9E9B95A08C9ECC3690AC9E1A53D0BC9DB9D370DC9C9862E0EC9D3933310C9DB9C37
11C8E1A33913C9CC8A3014C9DD9E3815C9E5AB4116C9E8B55218C9E8AC4219C9E6B04F1BC8EAAD421DC8F0B84E1EC9EFB54A1FC9EFB44721C9E8A332
22C9E9A43424C9F2B34225C9F4BA4D27C9EBA93E28C9F8C55F29C9F5B7462BC9F6BB4E2CC9F3B2402DC9FBCA652FC9F0AA3531C9F0AA3632C9F2AE3A
33C9F2AE3A35C9F7BA4B36C8FDCC6938C9FABF5239C9FBC1543BC8F4B13F3CC9E59A2B3DC9F8B6423EC8F0AA3740C9FCC35641C9F7B64443C9ECA12C
44C9F1A83046C9F9BD4F47C8F5AF3848C9F7B43E4AC9FECA624CC9E193264DC9D687244EC9C7741A50C9C16C1751C9D88A2553C9CF812454C9C26E18
55C9DD8F2657C9FBC25758C9FAC05359C9FFDF865BC9FED06E5DC9FBC7605EC9F9C96A60C9C06C1761C9EDA42E63C9E4992964C9DD902665C9F2AE39
66C9FAC96668C9EBA22E6AC8DB8F266BC9D486216DC9E399296EC9E59B2A6FC9EBA63471C9D88B2472C9E39A2C74C9CF801F75C9B4601376C9B46114
78C9F5C25D79C9F2B84D7AC9F1B74C7CC9F3BF597DC9EDAA377EC9DC962E80C9F2C05C81C9CA7D1F83C8E6A33485C8E29C2B86C9EEB75188C9E29E30
89C9E7A7378AC9EDB8538CC9EBB34A8DC9ECB9558FC9DC972C90C9E9B24C92C9CB812193C9D58E2594C9E3A63B95C9E7AF4897C9E9BA5C99C9E9BD60
9AC9E3A9419BC9E3AA439DC8E8BE649EC9DEA138A0C9E4B456A1C9D2912CA2C9D3922CA3C9D18E29A5C9DDA641A6C9DEAC4CA8C9DCA94AA9C9CF9538
ABC9C6872BACC9DCAD51AEC9D3952DAFC9D7A240B0C9D4A042B2C9D0922BB4C9D29936B5C9CD922FB6C8D4A449B7C9CF9633B9C9CD9637BAC9BE7F25
BCC9CA9334BEC9CC983BBFC9C78F30C1C9C8953AC2C8C38928C3C9C58F32C4C8C69134C6C8C5953BC7C9C5963EC8C9C49742CAC9C39743CCC9C19644
CDC9C09544CFC9B58028D0C9AA7324D2C9B27E27D3C8B27D26D4C9B78F41D6C9B38635D7C8AC7824D9C9B29049DAC9B08E47DBC9A27226DDC99F6D20
DEC895621BDFC9A07224E1C9A7935CE2C9A3894FE4C99C8146E6C88F6823E6C98E6B2BE9C97F6B3CEAC97D6839EBC97C6535ECC9795F2CEEC9786131
EFC9796539F1C977653AF2C977673EF4C9746238F5C86F592CF6C9715C31F7C96E5628F9C96E5B32FAC96B5427FCC8604315FEC95F4215FFC9634A1D
00CAC9862E01CAC9873003CAE8B75704CAE3A94206CAEBC16607CAEBBF6409CADFA23A0ACADA9B360BCBD899360DCBDA9B360FCBCB882F10CAD69634
11CAC17C2B12CAD8983514CAE9B75515CAE7B14C17CAD9993619CAD9963119CAD996311BCAD8932E1DCAEBAC3F1ECAEFB64B1FCBEFB44721CAF0B344
23CAF0B44A23CAF0B44A25CAEEAB3926CAE49B2C28CAEFB1452ACAF9C55F2ACAF9C55F2CCAE99F2D2DCAF9C35C2FCAF8BD4F31CAF2B24232CAEEAC3F
33CAFBC45A35CAF5BB5236CBFBC55C38CAFFD97D39CAFFDF853ACBFFDD833CCAF7B6423DCAF9BC4B3FCAFCC35740CAFCC65E42CAF7B43F43CAE49728
44CAF0A73046CAFBC05147CAFDC85F49CBE9A0334ACAF8B7434CCAEAA02F4DCAF5B3424ECAEEA42E4FCADB8C2451CAF0A83353CAEA9F2B54CAD78822
56CADF922657CAF5B34058CAFBC35959CAFDCB655BCAFFDD835CCAF9BF515ECBF7B94960CBD4842161CBE3972862CAD4842164CAE0952865CAECA32E
67CADD912668CBCB7B1D6ACAE9A02C6BCAD485216DCBC16F196DCBC16F196FCAC8771C71CAD0822072CAECA42E74CACC7D1E75CABE6C1877CAF6C45F
77CAF6C45F79CAEFB0407BCBF3BE587CCAF5C6647DCAEDAC3A7FCAF0BB5480CBE7A23181CAE29B2C83CBECB04384CBEAAB3D86CBF3C76987CAEAAF45
88CAEDB64E8ACAEDB7518BCAEAAD418DCAEAB44F8ECADD982C90CAC67B1E91CBE3A84193CBE2A13294CAE3A53A96CAEBBE6297CAEABD6099CBEBC46C
9ACBEAC0679BCBEAC46D9DCAE2AA449ECBE4B5589FCBC68125A1CAD6952CA2CAD89A34A4CAC88323A6CAD4952FA7CAAE6518A8CAE1B75EA9CAD79B34
ABCACD8B27ACCBCC8C27ADCAD59C38AFCBDCB25AB1CBD9AC52B2CAD29732B3CAD49E3DB5CABB7A21B7CBCF9531B8CAD19E3FB9CBCF9A3BBBCACA902E
BCCACC9635BDCACD9A3EBFCACA9434C0CBC38A2DC2CAC28829C3CACCA757C4CAC59238C6CAC89E4CC8CBC3933BC9CAC6A153CACBC2943ECBCAC1933E
CDCABF923FCFCA9C5F18D0CBBA9040D1CAAC7520D3CBBA974DD5CAB48736D6CBAB7724D7CAB18636D9CAB08A3FDACAAE8539DBCAA37223DDCA9F6F23
DECAA2762ADFCAA88A4AE1CA9E762EE3CA9E8347E4CA997B3EE5CA988450E7CA7F6026E8CB7E5E24E9CA7F6735EBCA7D6838EDCB7D683AEECA7B6739
EFCB795F2CF1CA7A6A41F2CA776336F4CA776840F5CB77663DF6CA736136F8CA705C30F9CB715C30FACA6F5C32FDCB6D582EFECA5F4114FFCA604215
00CCE6B24E01CCE3A84003CCEBC16604CCEABD5F06CCDEA03807CBE0A33B08CCCD8C300ACBC7842D0BCCE1A43A0DCCD796350ECCC17D2B10CCE3A63C
11CCE8B65312CCE7B14B14CCD7983615CBE4A94117CCE4A63B19CBDB9B371ACCD28F2F1BCCC67E271DCCEDB2471ECCE3A23A1FCCEFB44820CCEFB142
22CCF2BB5223CCEEB14425CCF8CA6826CCEFAE3F28CBF2B13D29CCFACA672BCCF9C7622CCCF5B8482DCCF8C0562FCCFAC65E30CCECA53232CBF9C765
33CBF5B44035CCFBC45A36CCF9BE5137CCF8BE5139CBFFD97C3ACBFFDD833CCCFECE6B3ECCFABF513FCBF2AB3540CBFABE5041CCFABE4F43CCF1AA35
44CBECA22E46CCFBC15447CBFCC45849CCE699294ACCE79B2A4CCCF7B33D4DCBFECC664ECCEFA93950CCF0A93351CCF2AC3852CCFAC05354CCD68621
56CCDB8C2457CCE2992F59CCF7B6425ACBFFDA7E5BCCECA22E5CCCF3AF3A5ECBF7B9495FCCFBC75F61CBE3972862CBD0801F64CCE1952765CCD98B23
67CBDD902568CCD181206ACCEDA7326BCCE2982A6CCBD283206DCCE69D2A6FCCF5BD5470CBE9A33272CCE9A23173CCDF952775CCC06F1977CBEBA839
78CCEEAE3E7ACCECA9377BCCEDAE407CCCF1BA507DCCDE982E7FCCFADA8680CBE7A23181CCE8A63883CCE29D3085CCE09A2D86CCEDB34987CCEAAA3A
89CBF0C1618ACCCF87268BCBEDBA568DCCD188238FCCD9922790CCE5A63992CCE6AA3F93CCF0CB7695CBE8B55296CCE9B95A97CCE6AF4999CCE2A437
9ACBEAC0679BCCE3AC459DCCE1A9439ECCDEA138A0CCC98322A1CCD99A33A3CBD18E27A4CCD99C35A5CCC98628A7CBC5832AA8CBE0B257AACCD3952D
ABCCDBA746ACCBCC8C27AECCD69C36AFCCD3962FB0CBD8A648B2CCD49E3DB3CBD1952EB5CCD19836B7CCD3A145B8CCCF9633B9CCD1A045BACCD0A044
BCCBCF9E44BDCCD0A651BFCCD1AC5CC0CCCFAA5AC2CCCDA554C3CCCBA14FC5CCC9A150C6CCC79C47C7CCC8A252C9CCC69F50CACCC08E34CCCCB57F29
CDCCBC903FCECCB68027D0CCBA8C38D1CBB68630D3CCB99245D4CBB68C3DD6CCB38B3DD7CCB08231D8CBAD7F2EDACCA57322DCCCA88036DDCBA57C32
DECBA88745DFCBA78847E1CCA2884DE2CC9D7C3CE4CC977E46E5CC8D7037E7CB7F622AE8CC806129EACC7D5F26EBCC7F6634ECCB7E6A3CEECC7D6737
EFCC7D6839F1CC7B673AF2CC796334F3CC796538F5CB77663DF6CC77663CF8CC75643BF9CB715C30FBCC715D31FCCC6E5526FECC6E5B32FFCC6B5427
00CDE6B04B01CDEBC06403CDE7B45104CDE0A33B06CDCE8D3107CDCA872E09CDE2A53B0ACDD99A360BCDD797350DCDCA872F0ECDDD9F3810CDEABA5B
11CEDB9C3812CDE5AC4514CDCF8D3115CEE2A43A16CDE3A63B18CDDFA1391ACDE4AC471BCDD998331CCDC880281ECDECAE401FCDEFB64D21CDE8A638
22CDF1B64A23CDEFAE3C25CDF3B94C27CDF9C96728CDFACC6B29CEFFDC862ACDFBCE6E2CCDFBCB682ECDF5B7462FCDF6B94A31CDF7BB4D32CDF3B74B
34CEDB8F2835CDF1AB3536CDFFD37337CEF8C25B39CDFCC8603BCDFABE503CCDFFCF6C3ECDF8B9473ECDF8B94740CDF1A83041CDF9BD4E43CEF6B645
44CDE3972946CDF9BA4848CDEFA63149CDF9B9464ACDF9BC4C4BCEF5B3414DCDECA12D4ECDD07E1E50CDE89E2F52CDF7B54153CDDA8D2954CDDB8C24
55CDCD7B1D57CDEBA33159CDFFD77959CDFFD7795BCDCD7B1D5CCEE3982B5ECDFDCD695FCDF5B33F61CDFAC45B63CDFCCB6764CDE0972F65CDEFAF43
66CEF6BB4C68CDDD91266ACDF0AD3A6BCDEDA8366CCDE398296ECDF4BC536FCDEAA53570CDE9A02C72CDDA8F2874CEAB550F75CDCD7F1F76CDD78B24
78CDF2B94E79CDF6C7667ACDF6C6637CCDEEAF407DCDEDAD3E7FCDF3C05B80CDEEB14382CDEDAF4083CDEFB85084CDE19C3086CDEAAE4387CDEAAB3D
88CDD58E2A8ACDCB80208BCDC97D1F8DCECC82218ECDC77B1E90CDE09D3191CDEAB44F93CDEEC76F94CDEBBB5C95CEE5AB4297CDE3A73D98CDE6B24E
9ACDE7B6569CCDE2AA439CCDE2AA439ECDE8C069A0CDDCA038A1CDDFA741A2CDDBA03AA3CEDDAA4BA6CDCE8B25A7CDCE8D2BA8CDE2BC68AACDD89E38
ABCDD29128ACCDDAA747AECDDDB35CAFCDC48327B0CDC18129B2CDCC8E29B3CDCF932FB5CDD29C3BB7CDD1A044B8CDCF9734B9CDD09D40BACDD6B466
BCCECC9B43BECDCEA048BFCDCD9E46C0CDCB9C43C2CDCBA04BC4CDC7973EC5CDC69840C6CDC79B47C8CDC7A254C9CDC39641CACDC08F36CCCDC19848
CDCDB57F2ACFCDBC9140D0CDAA711FD1CDB37E28D3CDB99448D5CDAD7A25D6CDB38B3ED7CDAE7F2DD9CDAB7C2ADACDAE8A43DCCDA57728DDCDA88641
DECDA5813BE0CDA17F3CE1CDA08346E3CD9A8149E4CD947E4AE5CD887240E6CD856D39E8CD836934EACD7E5E24EBCD7D5B20EDCD7F6734EECE7F6633
EFCD7E693AF1CD7B6230F2CD795F2CF4CD786131F5CE796334F7CD776439F8CD77663CFACD746034FBCD736035FCCD715D31FECD6E5526FFCD6F5B31
00CEECC36A01CEE8B85702CEE1A53D05CFDA9B3606CFE2A53A07CFD99A3608CFD797350ACFC9862E0BCEC27D2B0DCEE3A63C0ECEE7B24C10CFD99A37
11CEDB9C3812CFE1A33A14CEE5AB4116CEDFA13917CFE9B55318CFE8B44F1ACEEBBB5C1BCEE9B95D1CCFE0A23B1ECEEAB14A1FCFE7A83E21CFECAC3C
22CEF2BB5324CFF6C76525CEF1B54626CEF6C25C28CFF3B64729CFFCD3772BCEF8C25A2CCEF8C45C2DCEF2B03E2FCEF8C05531CFFFDE8731CEFFD77B
34CEDB8F2834CEDB8F2836CEE9A02E37CFF7B84739CFF7B8463ACFFDCC663CCEFFDB7F3DCEFFE6923FCEFBC25640CEF7B74542CEFFD06D43CFFFD778
44CEF3AC3646CFFABD4E48CEF7B43E48CEF7B43E4ACEF7B8464CCFDB902D4DCFFDC75E4FCFF4AF3A4FCEFCCA6651CFE1942853CEFECF6C54CFDA8B24
56CED8882257CFDB8C2459CFD484215ACFDF92265BCEDD90265DCFE3982B5ECFF6B74560CFECA53461CEF4B23E63CEFBC86164CEF9C35965CFF8C25A
66CFF4B33F68CEF6BA4C6ACFF8C35B6BCFF5BC526CCFEAA3306DCEF4BD566FCEEFAF4071CFF7C45F72CFE0972B73CECF812075CFD88B2477CFF7C866
78CFFBD77F79CFF6C5637BCEF6C8687CCEE29B2D7DCEF7CE727FCFE7A02D80CFE9A93B82CFF2C25F83CFE9AE4784CEF2C36386CEDE962887CECE8321
89CEC2751C8ACFC5791D8CCFC4781E8DCFD48B248ECFBE711A90CFD5923191CEEAB65293CFDD9C3295CEE5AB4295CEE5AB4297CEE7B24F98CFDD9A2C
9ACEE7B6569BCEE1A4399DCFE6B95C9ECFE9C26B9FCFC88831A1CFD3922EA3CEDDAA4BA4CFE1B256A5CFD59A38A6CFC07A21A8CEE1B962AACFD99E38
ABCEC17D23ADCED4962CAECFD7A03DB0CFD9A94EB0CFD9A94EB2CFCE9433B4CFDCBB6CB5CFDAB565B7CFD3A348B8CFC28325B9CFCA8F2CBACFC88E2F
BCCECC9B43BDCEC78E2DBFCECFA551C1CFCFAB5DC2CECEAC5FC3CFC48E30C4CEBE8528C6CEC79E4CC8CFC3943EC9CEBF8B2FCBCEBC8931CCCEC39E52
CECFBC9446CFCEB8862FD0CEAF7924D1CFB47F26D3CFB78F41D4CFB2812CD6CFA36E21D7CEA97625D9CEAD8233DACEA97E31DCCFA78036DDCFA88845
DECFA58442E0CF9D7934E1CF9C7F41E2CF946F2CE4CF896F3AE6CF866B34E7CF876E3AE8CF887444EACF836832EBCE80632BECCE7D5C21EECF7D5D23
F0CF7F6735F1CE7D6737F2CE7D6839F3CF7D6738F5CF795F2CF7CF786131F7CE7A6940FACF776438FBCF77663CFCCF76663DFECF736036FFCF725D32
00D0DB9C3701D0D4933303D0CC8A3004D0DFA03806D0D9993507D0D7973509D0D493330AD0E2A53A0CD0E8B5510CD0E8B5510FD0D7963510D0D19033
11D0E4A83F12D0E2A53B14D0DFA13915D0E4A73E17D0E9B55219D0EBBD5E19D0EBBD5E1BD0E8B14A1DD0C6812D1ED0CD862B1FD0D08B2E21D0EEB54C
22D0ECAE4124D0F6C76625D0EBAA3C26D0F4BE5728D0F3B84B2AD0FCD3772BD0FBCF702CD0F4B94B2ED0F8C25A2FD0F6BA4B30D0F8C15732D0F8BE51
33D0FCCA6535D0EFA83436D0F3AF3A38D0EBA43439D0F7B8463AD0F6B23D3CD0FFD5753ED0F8B9473ED0F8B94740D0FFDF8742D0FBC35843D0F2AB35
44D0FABE4F46D0E9A13347D0F2AE3B48D0FFD5744AD0D484214BD0E199324DD0FCCD6E4ED0FFD7784FD0FECC6551D0DF932B52D0D1822254D0E09326
55D0D1801F57D0C7751B58D0BF6B175AD0B059105CD0ECA32E5CD0ECA32E5ED0F0B2485FD0F2B03E61D0F3B24062D0F9C15664D0F6B94965D0E9A02D
66D0F5B84B68D0EBA4316AD0EDA6336BD0EAA2306CD0D587226DD0EBA4306FD0F7CD7470D0FACF7072D0E2992B73D0B8651575D0CF822377D0F4BD55
78D0F6C76679D0F8CF727AD0F0B64C7CD0F7CC6F7DD0F2BD567FD0EAA73481D0EBAB3B82D0E6A73D83D0DE962985D0C4761C86D0BC6C1888D0C4771D
89D0D188248AD0D58D268BD0BC6E198DD0BD701A8ED0B7691790D0EDC16791D0E7AE4693D0EABB5D95D0E6AE4796D0E9B75697D0E5AB4398D0E2A73D
9AD0E2A63B9BD0E3AE4B9DD0E9C1699ED0DBA341A0D0D6942BA1D0D99B32A3D0D7962CA4D0DB9F38A6D0AD6216A7D0C98626A8D0D99E37AAD0D69830
ABD0DBA746ACD0DEB35BADD0DBAE54AFD0D7A343B0D0D8A649B2D0D49E3CB3D0D19733B5D0D2A043B7D0D5A952B8D0D09C3EB9D0D2A44BBAD0CF9D42
BCD0C78D2DBED0C68F33BFD0CA9639C0D0CFAA5AC1D0CA9C44C3D0C89A43C5D0C5953EC6D0C69A46C7D0C3933CC9D0B9842DCBD0A06520CCD0C09848
CDD0B9842BCED0B17B25D0D0BB9243D1D0B68733D3D0B68B3BD4D0B28330D6D0AD7D2AD7D0B28E45D8D0AC7E2DDAD0A57629DCD0A57C31DDD0A58039
DED09C6E24E0D0997129E2D0947941E3D088662AE4D08A703AE5D089703AE7D0876D36E9D0887444EAD0856D39EBD0836730ECD0836935EED07F6027
EFD07D5D23F1D07F6734F2D07F6A3AF4D07D6737F5D07D683AF6D07A602EF8D0796334F9D0796538FBD0776336FCD077663BFDD0776840FFD0746237
00D1D1903201D1CD8B3003D1E0A23905D1D7973506D1CC8A3007D1C7842D08D2E6AC440AD1E9B8570BD2E5AC440DD1D798360ED1CE8C3110D1E5AA40
11D1E0A13912D2DC9E3914D2E8B24D15D1E8B14B17D1ECBF6218D1EAB9581AD1E7AF461BD1E7AF471DD1E0A33C1ED1C47D291FD1C37A2621D1EBAE42
22D1F4C66723D2ECB24925D2F4C56526D2EFAF3F28D1F5BF5829D2EFAF3F2BD1EEAC3C2CD1F3B4442ED2F8C45E2FD2FBCD6B31D2FCCE6D32D2F9C55E
34D1FDD17034D2F5B33F36D1FAC35938D2F1AA3339D1F6B43F3AD2F7BC503CD1F6B6453DD1F9BC4D3ED1FFD27140D1FFE48E42D2FECC6743D1FBC256
44D1F7B64246D1FABE4F47D1FAC15749D2FCC55A4AD2FDC9624BD1FECD684DD2FFE0874ED2FDCB6550D1D0812652D1F2B04052D1F2B04054D1D07F1F
56D1EBA22F57D1E3992D58D1DE92295AD1A84E0C5BD1B058105DD1EBA02C5ED1D1811F5FD2DB8E2561D2F8BD5062D1E99F2E64D2F2AF3B65D1ECA633
67D2F1AB3368D1E89F2D6AD2F0AF3E6BD2EEA7326CD2F7C0576ED2F6BF576FD1F5BB4E70D2E69D2A72D1D78C2774D1C5751B75D2ECAD4076D1EBA736
78D2F5C25D79D2EAA8387AD1EEB0437CD2F0B64A7DD2F2BF5C7ED1F0B54980D2EEB24582D1D1862283D1C2731B85D1C5781D86D2D1872387D2BE6F1A
88D2C87B1E8AD2BE701A8BD1C87D1F8DD1BD6F1A8FD2E6AB4290D2E9B24B91D1E9B34E92D1EAB65294D1E5A73B96D2E5AC4497D1E7B95D98D1E8B859
9AD1E9BF659BD2E2A9419DD1DD9D329ED2DFA63F9FD1DB9C34A1D2DDA43FA2D2D28F28A3D1C98322A5D1DFAC4AA7D1C98625A8D2E2BA64AAD1D9A648
ABD1DFB55EACD2DCAE53AED1D79F3CAFD1DCB35DB1D2D5A141B2D1D8A94FB4D2D4A345B5D1D6A84FB6D1D7AE59B8D2CF9938B9D2D09F44BAD2CA8D29
BCD1CA902DBED2C89337BFD2C8902FC0D2CDA450C2D2C58F33C3D2C99F4CC4D2C28A2CC6D2BC8328C7D1BE882BC9D1C0913BCBD2B57D26CCD2B9832A
CDD1BC8E39CFD2BE9C53D0D2B88833D1D1B88B38D3D2B2822ED4D1B18331D6D2AC7A25D7D1AE8233D9D2A17125DAD2A47526DBD1A67E34DDD2A3813C
DED29F7A35E0D198712AE1D1967A40E2D18E753EE4D28B6E35E6D2896A2FE7D189713CE8D18A7544EAD1876F3CEBD2876F3BECD2887444EED2836731
EFD2836B37F1D17E5F27F2D27D5B20F4D17E6736F5D27F6939F7D27D6839F8D179602DF9D27A602DFBD2796334FCD179683EFED177663CFFD177673F
00D3DFA13901D3D99A3602D2E0A23904D3C6822D05D3DC9D3707D3E9B75509D3E5AC440AD3DA9B370BD3D291320DD3E5A93F0ED3E3A63B10D3DFA139
11D2DFA03812D3E8B34E14D3ECC16515D3ECBE6017D3E9B45018D2E8B34D19D3E7AF471BD3E3A53B1CD3DB9C371ED3E3A53C1FD3DE9F3921D3D69333
22D3E4A33824D3EFB54B25D3EBA83726D3F2BD5628D3EFB24529D3E9A5362BD3F7C35D2CD3FFDD882ED2F8C45E2FD3FCD07030D2FCD17232D3F0B041
33D3F8BE5335D2FBC86136D3FAC86438D3F9C25839D3FDCC683AD3FAC45B3BD3F5B0393DD2F9BE503ED3F5B23E40D2FFD67742D3FFD77843D3FFDA7F
45D3FFEB9946D3FFD37147D3FFD57549D3FFE0874AD3FFD3724CD3FFD3724DD3F6B43F4FD3FBC55D50D3F3AF3C51D3FDCB6553D3FECE6A54D3FFD474
55D3F1B04157D3F0B55158D3C7751E5AD3D789225BD3AA520D5DD3B862145ED3E49C325FD3D3842160D3E89E2D62D3EEAB3C64D3FAC66066D3FBCB67
66D3FBCB6768D2EDA42F6AD3EDA7346BD3F3B2406CD3EDA9366ED3E7A0306FD3D6892371D3C6761B72D3BA671674D3E39A2C75D3E69F2F76D3EDAD40
77D3F1B85079D3EBA7367BD3EEB1447CD3EEB1457DD3EBAA397FD3F2BD5780D3F2C15D82D3F6CF7583D2D78D2585D3D88E2586D3CE832187D3DA9227
89D3D68D258AD3E19C2C8CD3C87E228DD2BB6D198ED3E09E3190D3E7AD4492D3ECBE6092D3ECBE6094D2E8B45096D3E6B04A97D2E5AD4598D3E8B858
9AD3E6B6589BD3E8BC619DD3E4B2519ED3E4B658A0D3DFAB4CA1D2DDA43FA3D3C47E20A4D3C07A20A5D3D49631A7D3DEB35CA8D2E2BA64AAD3DFB55D
ABD2DCAC4FACD3DCAF54AED3D59C3AAFD3D2962FB0D2D39832B2D3D6A345B3D3D49F3EB5D3D4A449B6D3D3A348B8D3CE9533B9D3D1A34CBAD3CE9A3C
BCD3CE9F46BED3C68D2DBFD3C79133C0D3CA983EC2D3B87D26C3D3BD8329C4D3C5933AC6D3BB8124C8D3BB8428C9D3BD903FCAD3C29D52CCD3AD7421
CDD3B68128CFD3B78630D0D3B6842DD1D3B88E3DD3D3AC7824D4D3B28432D5D2AF7E29D7D3AF883FD9D3A98036DAD3A67B2FDBD3A7823ADDD3A0782F
DED29F7A35E0D3907134E1D38E6F32E2D38D6D31E4D38E7641E5D289692DE7D388682CE8D2896F39EAD3886E39EBD3866B34EDD2856C37EDD2856C37
F0D3836A36F1D27E5D22F2D37F6129F3D37D5D23F5D37F6633F6D37E6735F8D37D6838F9D37D6737FBD379602EFCD2796538FDD3786130FFD379693F
00D4D8993502D4C37F2B03D5E3A63C04D4DFA03806D4EABA5A07D5E1A53C08D5D696340AD4CC892F0CD4E5A93D0DD4DD9E380ED4DFA03810D5E8B24C
11D4E8B14A12D4EABA5914D4EABA5A16D4E8B14A17D5EAB85619D4E7AE4519D5DE9F381BD4D999361DD4E5A83E1ED4E4A9421FD4CA872F20D5C17B2A
22D4EBB14824D4E4A23525D4EEB64E26D4F1BB5528D4F5C35F29D4EEAE3E2BD4F6C25C2CD5F7C5612DD4F5BD522FD5FCD37730D4F9C76232D4FCCE6E
34D4F5B54335D5F9C25836D4FBC96438D4F3B14039D4F3AF3B3BD4FAC2573CD4F1A9333ED4F9C0543ED4F9C05440D4F7BA4B41D5FAC55C43D4F5B13B
44D5F9BC4C46D4EFAB3B47D4F8BB4D49D4FAC7644AD4FFCF6C4CD5FECD694DD5FBC55B4ED5FFE38C50D4FECE6951D4FFD57552D5FECE6A54D5FECE6A
55D4F4B03A57D4FED06E58D4FCC96359D4EEAE455BD5F9C6635DD4C370195ED4BD691660D4EBA63761D4DE973462D4E89F2F63D4EEA83465D4EEAF46
66D4F6C15B68D4FBCC696AD4F3B4436BD4F5B8496CD5ECA5316DD4F0AB376FD4E8A84070D4D3852172D4C3721A74D4F2BA5375D5EBA83A76D4EFB245
78D4EEB24879D4E49C2D7AD4E6A1337CD4D88E277DD4E5A2347FD5F2C05C80D4F0BA5282D4EBAD3F83D4EBB04685D4D2882386D4D48A2487D5BB6C18
88D4BE701A8AD4D48B248BD4DD972B8DD4DD9A308FD4E29E2E90D4E9B24C91D4EFC97192D4ECBF6194D4EBBD5F96D4E5AA4197D5ECC66F99D4E5B14E
99D4E5B14E9CD5E6B7599DD4E4B1509FD5E3B459A0D4DDA441A1D4D89A32A3D4D08D27A4D4D3912AA5D4DDA745A6D4BD761DA8D4E1B75FA9D4E1BB67
ABD4E0BA66ACD4E3C67BAED4D8A343B0D4D5A03FB0D4D5A03FB2D4D5A242B4D4D6A74DB5D4D4A346B7D4D4A64EB8D5D5AD5AB9D5D3AA55BBD4CE9D42
BCD4CD9A3EBDD4CA9333BFD4C7902FC0D4CB9F49C2D4B47721C3D4C5943CC5D4BB8227C6D5C49743C7D4C08E37C9D5BF8F36CAD4C0923DCBD5A76C1D
CDD4B7832ACFD4BB9446D0D4B88D3BD2D5B68D3ED3D4B38B3FD4D4B59249D5D4B38D42D7D5AF8D47D9D5A57828DAD4A77F34DBD5A0762EDCD4A27A32
DED5957231E0D4907338E1D48F7033E3D48D6F33E4D48C6B2EE5D48F7A47E7D48A6C31E9D48A713BEAD4896F39EBD489713DECD489723FEED5876E38
F0D4846A36F1D4846D3BF3D4806229F3D5836A37F5D47D5D24F6D57D5C22F8D47E6837F9D47E693BFBD57D6737FCD47A602DFDD47B683BFFD4796538
00D6D08E3102D6E4A83F03D6EABA5B04D6E8B24D05D6E4AA4207D5E1A53C08D6DD9E380AD5E3A73F0BD5E3A63B0CD6DFA1380ED6E8B34D10D6ECBE61
11D6EDC26612D6EAB75514D6E6AB4115D5E7AF4717D5EAB85618D6DC9D371AD6DB9C371BD5D897351CD5E7AE471ED6C5812C20D5C17B2A20D6CA872F
23D6DC9A3523D6DC9A3525D6F1C15F27D5F1BC5528D5F1B74B2AD6F3BD552AD5F4BF582CD6F7C7642DD6FAD2752FD6F9CA6831D6F7C15932D5FBCE6C
33D6FED77B35D6F9C55D36D6FBC96537D6FAC86239D6F4B5463AD6F9C55F3CD6F6B6433DD6F9C1583FD6EEA93740D6F9BD4F41D6FCC75F43D5F6B542
44D5F9BC4C45D6F7B94747D6FDCC6649D6F9BD4E4AD6FFDA7E4CD6FCCB674DD6F8BA494ED5FFE38C50D6F9BE4F51D6F0AB3853D6F3AF3954D5FECE6A
55D5F5B13B57D6F6B64459D5DB8F295AD6F8BE515BD5F9C6635DD6FAC55D5ED6EBA63660D6EFAD3E61D5E49D3262D5DA8D2664D6EEAF4565D6C27019
67D6DB8E2668D6D5882369D6D587226BD6D9902E6CD6E6A1366ED6EDA9386FD6EDA73171D5D88D2672D6F2B54773D6F1B24275D6EFAD3A76D5F6C868
78D6E7A53A79D6DB91277BD6C6781E7CD6DA932D7DD5F2C2627FD5F2C05C80D6EEB44882D6F2C15E83D6E4A03185D5DE972A86D6EFBC5887D5BB6C18
88D6BE6F1A8AD6CB80208CD5D188238DD6F2CE798FD6F3D38190D5E8AF4591D5EEC66C93D6E3A53995D6ECC36996D6E5AC4397D6EABD6098D5E6B24E
9AD6E7B95B9BD6E4B04C9DD6E0A53C9ED6E2B45AA0D5D7962CA1D6D5952FA3D5AE6316A4D6C9882AA5D6E2B75DA7D5C68326A8D6E0B55CAAD6E3C577
ABD5E2C172ACD6E0BD6CAED5DEBA69AFD6DDB866B1D6DDBA6AB2D6D5A142B4D6D3A041B5D6D2A042B6D6D5A952B8D6D3A953B9D6D0A146BBD5D2AB59
BCD5CC983ABED6CB9A3FBFD6CEA552C0D6CB9D46C2D6C5943DC3D6C89C46C5D5C18C2FC6D5C49743C8D6C59E50C9D6BF9545CAD6AB701ECCD6B47D24
CDD6B6812ACFD5BD984ED0D6B5852FD1D6B48531D3D6B38B3ED4D6B18636D5D6AA7A28D7D6AB8033D9D5A57828DAD6A3792EDBD6A27C36DDD5996F27
DFD6916E2DE0D6927336E1D692773EE3D68D6929E4D68C6928E5D68D6E31E7D68F7843E8D58B6E35E9D68B6D34EBD6896A30ECD68A713CEED689703C
F0D5877343F1D6887445F2D6856C38F4D6836B37F5D681652EF6D680622BF8D67E6028F9D67F6734FBD67E6736FCD57D6738FED67C6535FFD679602D
00D7E3A63C01D7E7B24D03D8D99A3604D7E5AB4305D7DA9A3607D7E1A43B09D7DC9C370AD7DFA0380BD7E0A23A0DD7E8B14B0ED7E9B75510D7EBBD5F
11D7EAB95812D7E9B44F14D7E7AE4515D7E9B55117D7DA9A3618D7D08E311AD7E7B04A1BD7D898361CD7C47F2C1ED7C27D2B1FD8DC9D3721D7DC9D37
22D7E3A53A23D7D28F3025D7F2C66827D7F0BB5528D7E8A73A2AD7F2BB532BD7F0B64B2CD7F4C0592ED7F6C35E2FD7F4B94D30D7F8C76332D7F7C25A
34D8FDD47735D7F7C05636D7F8C25938D7F7BD5139D7F1AF3D3BD7F4B4413CD7F3AF3B3DD7F1AB363FD7F9C05440D7F9BF5241D7F3AE3843D7FDCC67
44D7FDCC6746D7FBC65D47D7FBC65C49D7F2AF3D4AD7F7BC504CD7F7B8484DD7FBC55C4ED7FFE1894FD7FDCB6651D7FCCA6353D7F3AB3254D7F4B03C
55D7F3B24157D7F4B03959D7F8BD505AD7E2992F5BD7F6B7475CD7ECA4315ED7F1AC385FD7CE802361D7DE942C62D7CC7B1D64D7DE942D65D7EFB044
66D7ECAE4868D7C1712069D7DE92266BD7DC922A6DD7EAA6376ED7EAA3306FD7EFAF4070D7E5A13572D7F4BE5773D7F6C45F75D7E0982C76D7D08321
78D7D4882379D7E198297AD7D68B247CD7D991297DD7EAAB3F7FD7EAAD4280D7E6A23382D7D8902B83D7CA7D1F84D7C3751C86D7CD842588D7B86817
89D7C4771D8AD7D78F268BD7EAB85A8DD7EDBD5D8FD7EEC36790D7EBBB5992D7E7AF4793D7EABB5C94D7DF9C2F96D7E4A83D97D7E5AD4599D7D5932E
9AD7E5B2509BD7E0A3389DD7D8962C9ED7CD88269FD7AA5D14A1D7BF771EA2D8D79B36A4D7DBA748A6D7E2B962A7D7DFB155A8D7DEAE51A9D7E2BF6D
ABD7E6CF8AADD7DEB864AED7DFBD6DB0D7E3D08EB0D7E3D08EB2D7D19631B4D7C88E32B5D7D8B362B7D7D2A246B8D7D1A248B9D7CF9D40BBD7CE9D41
BCD7CFA54FBDD7D1AB5BBFD7CEA654C0D7CCA24EC2D7C58F31C3D7C59439C5D7C9A75CC6D7C18F36C7D7BF8B2FC9D8BF9545CAD7B9852CCCD7BF9A4E
CDD7BC913FCFD7BA9345D0D8B68938D1D8BB9D59D3D7B48E43D4D7A97728D6D7AA7B29D7D7A67729D9D7A8843EDAD7A5833FDBD79C7126DDD784591D
DED7916B29E0D7906B29E1D793763BE3D7907235E4D78D6A29E5D78D6B2CE7D78C6D30E8D78D7239EAD78B6F36EBD7896A2FECD788692DEED789703B
EFD7886F3AF1D7876D38F2D8876D38F3D7866F3DF5D7846D3BF7D7806129F8D77E5C21F9D77D5C21FAD77F6734FCD87F6634FED77D6737FFD77D6839
00D8E9B95801D9E5AB4402D8E5AC4304D9DFA13906D8E4A83F07D8E3A53B09D8DFA0380AD9E8B34E0BD8E7B14D0DD9EDC3680ED8ECC06310D9E7B048
11D8E8B14A13D8E8B34E14D9DFA03816D9D4933316D9D4933318D9E4A93F1AD9C17B2A1BD8C27D2B1CD9C9852E1ED9DC9C3720D8E0A23921D9D79735
22D9D08E3124D8E3A43925D9E5A83E27D9EFBB5628D9E9AA3E2AD9DD98302BD9F5C6662CD8F5C35F2ED8F6C5602FD8F9CD6F31D9F1B54832D9F0B03F
33D8FBCE6D35D8FCD07136D9FAC96538D9F0AD3A39D9F2AF3B3AD9F3AE383CD9EAA3333DD9F3AF3A3FD8FAC35840D9FCCA6542D8F9C15543D8FED170
45D9FED27146D9FBC76048D8EDA83748D8EDA8374AD8EBA2304BD9F7B7454DD9FAC3584FD9F9BE5050D9F8BD4F52D9F7B74552D8F5B44354D9F0A731
55D9F1AB3456D8F2B24259D8F9BF5359D8F9BF535BD9F2AD365DD9F4B3405ED8F3AF3A5FD8F1AA3261D9F2B34563D9F3B24064D8F1B04265D8EFB34C
67D9CF7F1F68D8F5C05C69D9D083256BD9F4C15F6CD9F4BE576ED9FACE6F6FD9FACD6E71D9EDAD4072D8FEDC8773D8F0AE3B75D9DC912676D8E49C2E
78D8E69E2B7AD8ECAF447AD8ECAF447CD8D084227DD8C5771C7FD8E4A33A80D8DC973082D8DA912683D8D9902684D9D48A2486D9CA7E1F87D9EABA5F
89D8C97E1F8AD8DA952C8CD8E8AC418DD8EAB34C8FD8EDBE5F90D8E8AE4592D9EAB75593D8E7AE4694D9EABC5E95D9EABE6397D8E4AB4398D8E7B656
9AD8E1A53B9CD9C883249DD8BB711B9ED8A85A12A0D8BF7820A1D9DFAC4BA2D9E2B458A3D9DFAC4BA5D9E1B65DA7D8E2BC68A8D8DDAD4EAAD9DCAD50
ABD8DBA94BACD8D9A544AED9DCB45FB0D9D7A74BB1D9D49F40B2D8CB8F2DB4D9D4A54AB5D9D3A247B6D8D3A54DB8D8D3AA55B9D9CE9B3DBBD8D3AE5E
BCD8CFA651BDD9CEA44FBFD9C79337C1D9CAA14EC2D9C89A44C3D8CFB672C5D8C69D4BC6D9BE8B32C8D9B78027C9D9C19848CAD8BC8A31CCD9BC903D
CED8BB9446CED9BB9446D0D9B68B3BD1D8BB9D59D3D8B49148D4D9AF863AD5D8AB8032D7D9A87E32D9D89D6F25DAD9976C23DCD894702EDDD994702D
DED884591DE0D9906A27E1D9927130E3D993753AE4D9947B44E6D9907338E7D98F7034E8D98E6E32EAD98C6C2FEBD88C723BEDD98A6D33EED988682C
EFD8896E38F0D9896D36F2D989723FF3D8876F3CF5D9887545F6D9856D39F8D9846B38F9D87F5F26FBD87E612AFCD87F6634FDD9806835FFD87E6839
00DADFA23A01DAD6963403DAE3A73D05DADB9B3606DADFA13807DAE0A13909DAE8B14B0ADAE9B5500CDAECBF620CDAECBF620EDAE8B34E10DAE7AF46
11DAEAB95812DAE5AA4014DAD6953416DAE5A93E17DAE4A73E18DACC893019DAC17C2A1BDACB882F1CDACD8B301EDADFA0381FDAE2A33A21DACF8D31
23DAE7B04B24DAE9B24C25DAE6AB4026DAD9983628DAEDB8532ADADF9A312ADADF9A312CDAEDAD3B2EDAF6C6652FDAFAD27730DAF1B64A32DAF1B343
33DAF5BC5134DAF8C66136DAF9C76238DAFED77B39DAE69F323ADAF3B3433CDAFCCC693EDAF2B2433FDAF7BC4E40DAFBC86141DAFAC45B43DAF8BD4F
44DAFFD47546DAFFDB8047DAFAC45B49DAFAC2584ADAFBC65D4CDAF9C2594DDAF8BD504EDAF6B54350DAF6B74851DAF0A83252DAF6B54254DAF5B13C
55DAE0942857DAEFA83559DAF1B2465ADAF5B5425BDAF2AE395DDAF2AF3C5EDAF5B6455FDAF7BF5561DAF9C45C63DAE89E2C64DAEAA02C65DADC9025
67DAF0AB3768DAFACB686ADAF0AF406BDAF2BA536CDAE8A02F6EDAE8A63C6FDAECAA3B70DADA902B72DAD0832373DAECAC4075DADF952876DAD08321
77DADD942979DAF0B4477ADAEFB0407CDAF1BB547DDAF2BF5A7EDAEDB14580DADA932D82DAD0852283DAD58C2484DAD58B2485DAD2872387DADD972B
88DAD8932E8ADADC972C8BDACC82228DDAD892298EDAF5DB8E90DAE8B24D91DAE9B55093DAEABA5A94DAEABE6396DAE9BB5D97DAE7B75699DAEBC56F
9ADAE2AA459CDA9E4E0E9CDA9E4E0E9EDADCA038A0DADEA33AA1DAE0AC4AA2DAE5BE68A4DAE0B153A5DAE5C372A7DAE4C475A8DADDAE51AADAD8A546
ABDAD9A646ADDAD7A241AEDADAAD53AFDAD8A84CB0DAD6A547B2DAD19C3EB3DAD4A54CB5DAD19D3EB6DAD5AD5AB7DAD5AF5DB9DACF9E43BBDAD4B468
BCDAD0A856BEDAC99537BFDAC99940C0DAC7953AC1DAC89840C3DABD852AC5DAC69F50C6DABF8F39C7DAB67D25C9DAC19A4CCADABD8F39CBDAC3A763
CDDABB9344CFDAB78D3CD0DAB89348D2DAB28737D3DAB08739D4DAAE8639D6DAAD8C48D7DAA67E33D8DAA37A30DADA916723DBDA926721DDDA8A5F1E
DEDA946F2DE0DA865A1CE1DA906B28E2DA92702FE4DA927438E5DA947D47E7DA91753BE9DA8D6C2EEADA8D6F33EBDA8C6D31EDDA8D733CEEDA8B6E35
EFDA88682BF1DA8A713CF2DA896F39F3DA886F39F5DA876E39F6DA887241F8DA846A35F9DA846D3BFBDA806128FCDA7E5D23FEDA7F642FFFDA7F6734
00DBCF8D3101DBD7973503DBE2A53B05DBDFA03806DBDC9E3A07DBE7B14D08DBE8B14B0ADCEABA590BDCE8B24C0DDBE9B44F0EDBE7AD440FDBE7AE45
11DBE1A43B12DCCF8D3114DBD8983515DCE3A63D17DBCA862E18DBC37E2B19DBC27D2B1BDBD08D311CDCDC9D371EDCD796351FDBD8983521DCE7B14D
23DBE9B24B24DBE7AC4125DBEAB65227DBE0A23B28DBE1A23A29DCE9AD412ADCF0C1632CDCEEB2462EDBF4C3602FDCF3C15D30DBF7C96832DBF3BB50
34DCF6C56334DCF6C56336DCF7C55F38DBF8C35B39DBFBCE6E3ADCF3B3423CDCF5B84B3DDCFBCB673FDCFAC76040DBFBCA6541DBE69F3243DCF7BC4E
44DCF7BA4B46DBFAC35847DBFDCD6A49DBF7BA4A4ADBFDCE6B4CDBFED1704DDBF7B8464FDBF7B94750DBFAC45B51DBF8BF5352DBEAA13054DBF1AB35
56DBF1AA3357DBF8BD5059DCF4B74859DBF7BC4E5BDBF1AB375DDBEDA5315EDCF8BF535FDCF7BD5061DBF5B54362DBF7BD5063DBF4BB5165DCECA633
67DCDF942968DBF2AE396ADCF1B1426BDBE9A3336CDBF4B94C6DDBECAD436FDCEFB14571DBDC932B72DBD1842374DCF4C05975DBEDAC3C76DBF0B141
78DBF1B84D79DBF2BA517BDBD98F277CDCE39F337EDBF2BF5A7FDBE6A43880DBF0BA5382DBE6A73D83DBD2882584DBE39D2C86DBC87C1E87DBC3761C
89DBC5791D8ADBE0A5428BDCD289248DDBE09F358FDCEBB85590DBE7AE4491DBE8B04993DCE9B75594DBE8B95B95DBE8B85797DCE8BA5B98DBD89731
9ADBC681279BDBAA5C139CDBBC721C9EDBE9C674A0DBE0AC4AA1DCE4BA61A2DCE6C371A4DCE4BD68A6DBE2BB65A7DBDEB053A8DCD69932AADCD49833
ABDBD59A33ACDBD7A03DAEDBDAAD53AFDBD9AB50B1DCCD8F2AB2DCC48526B3DBCD902AB5DBD3A347B7DCD5B05EB8DBCF9E43B9DBD4B163BADBD0A550
BCDCCB983CBEDBCCA14CBEDBCCA14CC0DBC7953AC2DCCAA658C3DBC49238C4DCBB8327C6DCBE8B31C7DBBB8429C9DBB5822FCADCBD923FCCDCBE9A50
CDDBBD994FCFDCB3842FD0DCB38533D1DBB48B3ED3DCB08C44D4DCAD863CD6DBA9853DD7DBA88B4CD9DB9A7531DADB98732EDCDB926721DDDB8C611F
DEDC8C611FE0DB916923E1DC926A24E2DC885D1DE4DB926F2FE5DC927131E6DB947A42E8DB907338EADC8E6C2CEBDB8D6F33ECDB8C6D31EEDB8D743E
F0DB896A2EF1DB88692EF2DC886628F4DB89703BF5DC89713DF6DB876D37F8DC876E3BF9DB846B36FBDB836A35FCDB81632CFEDC80622AFFDB7E6029
00DDE3A63B02DDDFA13903DDE0A13904DDE7B04906DCE8B34F07DDECBF6209DDEAB8560ADDE8B24C0CDDE7AD440DDDE9B6520EDDE6AD440FDCE8B14B
12DDDFA13B13DDE8B24D14DDDD9E3915DDC6812D17DDC17B2A18DDCF8D311ADDDE9E381BDCDFA0381CDDE3A53A1EDDCF8C3120DCD3913320DDE8B24E
22DDE7AC4124DDE9B24B25DDECBD5D26DDE8B04828DDEBBA5829DDDFA0372ADDEBB5522CDCEEB2462EDDF1BB542FDDF1BB5330DDEFB34532DCF8CB6C
34DDF3BA4F35DDF6C45F36DDFACF7038DDF8C66239DDF9C9663ADDFDD5793CDCF5B84B3DDDEEAB3C3FDDE69E3040DDF7BE5242DDF4B23D43DDEFA934
44DCF7BA4B46DCFBC76147DDF7BA4B49DDF8BE524ADDFED1704CDDFAC45B4DDDFAC45A4EDDFBC8624FDDF8BE5151DDFBC75F52DCFFE08854DDFAC45A
55DCFAC55C57DDF1AD3B58DDFCCB675ADDF8BE515BDDFAC65E5DDDF0AD3B5EDDF8C1575FDDF4B64661DCF9C55E63DCF3B03B64DDF9C65F65DDF8C55E
67DDE0952968DDE0972B69DCEFA9336BDDF2B4456DDCF5C0596EDDF4B94D6FDDFACF7071DDF8CB6C72DDF9CF7273DDF8CC6E75DDF4BF5876DDF8CE71
78DDF9D17779DDF9D37A7ADDF0B84F7CDDEAA6337EDDEDAE3E7FDDF1BD5880DCDE962B82DDD9922A83DDF2C46485DDE39F3086DDCC812188DDC0731B
89DDCB81218ADCF0C4668CDDE7B3538DDDEBB6518FDDEAB75390DDE2A33991DDEBBD5E93DDEBBE6094DDEDC77095DDE6AF4997DDE6B25099DDE5B250
9ADDDFA43E9BDDD18E2B9DDDD999309EDDDFAA479FDDE3B355A1DDE4BC64A2DDE4BA63A4DDE1B45AA5DDDCA744A6DCDAA13BA8DDDDAF53AADDDDB057
ABDCD69A33ADDDD9A94DAEDCD9AA4EAFDCD49D3AB1DDD29D3EB2DDCE9431B3DCC38427B5DDD09D40B7DDCE993AB8DDD1A44DB9DCCC9536BADDCB9638
BCDCCB983CBDDCCDA450BFDDC38C30C0DDC7973EC2DDC18C30C3DDC28E34C4DDC18E33C6DDBE8A30C8DDBF933FC9DDB8852DCADDBF9B4FCBDDBC9444
CDDDB78B3ACEDCB4822BD0DDAF7E2AD2DDAE8233D3DDA97B2BD4DDA87C2ED5DDA67E33D7DD9F8142D8DD9D7C3BDADD997028DBDD99732DDDDD916622
DEDC8C611FE0DD8C601FE1DD936D2AE2DD926B25E4DD906823E5DD926E2CE7DD927234E8DD917234EADD8F6F32EBDD8D6928ECDD8D6B2BEEDD8C6C30
EFDD8C6F34F1DD8C723BF2DD8A6C31F3DD88682BF5DD896E37F6DD896F39F7DD89713DFADD887443FBDC836730FCDD846A35FEDD836A36FFDD806129
00DEE2A43A02DEDD9F3A03DEE7B14C04DEE8B14A05DEEAB95807DFEAB95709DEE8B34E0ADEE6AB410BDEE7AF470DDEE7AE460EDEDFA03810DED29032
11DEDEA03A13DED6953514DEC47F2C16DEC17C2A17DECD8A3018DFDB9C371ADEDD9E381BDEE4A73C1CDED492341EDED2913220DEE8B14A20DEE8B14A
22DEEAB65223DEE8B14A25DEE8B04826DEECBD5D27DEEBB95729DFDC9C372BDEE6A83E2CDEE9AA3C2EDEEEB64D2FDFEDB34730DEEFB54932DEF2BC53
34DEF8CC6C34DFF5C46136DEF9CE7038DEF8C76439DEEEAD3E3ADEF3B7493CDEF6BF573DDEEBA83B3FDEEEAC3B40DEF2AF3B41DEE8A43843DEF7C056
45DEF9C55D46DFF8C15647DEFFD97E49DEF9C35A4ADEFFD6794BDEFCCB664DDFFED3754EDEF6B84850DFEDA63451DEF3AF3A53DEF9C35954DEFFDA80
56DFFDCF6E57DEF5B74959DEF4B13C5ADEEFAA365BDFF2AD365CDFF5B94B5EDEF1AE3B60DEE49C2F61DEF5B84862DEFBCD6C63DEFACB6965DEFCD376
67DEEFAB3868DEF9CC6D69DEE9A3336BDFF4B94D6CDEC8791D6EDEECA7346FDFE29A2D71DFEBA73772DEEFAD3C73DEF1B84F75DFDE952977DEF4C15B
78DFC97C1F79DFD286227ADECF83227CDEEAAB407DDFE59E2C7FDFE19E3380DEF1C05D81DEDA922783DFEAAC3E85DEE9AC4086DEDF9A2E87DEE3A43C
88DEDD9A338ADFE6A93E8BDEE8B14C8DDFE0A23B8FDEE9B34D90DEE9B55191DFEEC87193DFECC36A94DEEECB7795DEECC66F97DEE4AD4898DFE7B85A
9ADEDC9D359BDEB469189CDFAF641A9EDEE6BE68A0DEDDA43EA1DEE4BB63A2DFE7C778A4DFDAA038A5DEDAA13AA7DEDBA645A8DEDBA94BAADEDAAA4C
ABDED8A342ACDED9A749AEDED59D39B0DED29936B1DFD3A041B2DFC2862CB3DED19C3CB5DFBE7F25B7DED4AD5BB8DECE9B3DB9DFCB9637BBDEC68D2E
BCDFCA983CBDDEC99940BFDEBC8229C1DEBF872AC1DEBF872AC3DEC28F35C5DEC08F36C6DEBE8A2FC8DEB78128C9DEBC8D37CADEBA8B36CCDEB78731
CDDEB4832DCEDEB89349D0DEB5934BD1DEAD7F2ED3DFA9853ED4DEA9853ED6DEA18343D7DE9F7E3CD9DE9D7C3ADADF9E7D3CDCDE99722CDDDE987330
DEDE916622DFDF916622E1DE8C611FE2DE936D29E4DE895F1EE5DE8C6321E7DE926F2EE8DF916E2DE9DF917030EBDE907134EDDF8F6F32EEDE8E6F33
EFDE8D6D31F1DE8F7A48F2DE8C723AF4DE88682BF5DE896A30F7DE896F39F8DE886F3AFADF8A7543FBDE87703DFCDF876F3BFEDE82662FFFDE836935
00E0E6AE4701E0E8B34E03E0EBBC5D04E0EDC26706E0E8B14A07E0E8B14A09DFE7AD430AE0EAB7540BE0E0A33A0DE0D290320EDFD797350FDFD59333
11E0CE8B3113E0C27D2B14E0C27C2B15E0CA872F17E0DA9B3618E0E1A33919DFDFA1381BE0CD8A301CE0D392331EE0E8B0491FE0E7AC4120DFE7AC41
22E0ECBE5E23E0E9B14A25DFECBE5F26DFEBB95728E0D796342AE0E8B0482BE0EEC4692CE0EBB9562DE0EAB1472FE0EBAD4030E0F1BE5A32E0EEB144
34DFF5C46135DFF3BD5436E0F3BA5037E0F2B94D39E0F7C5613BE0EBA9393CE0F8C6613EE0FBD1733FE0E69F3240E0F0AE3B41E0F9C55F43E0F0A933
44E0F3B34246E0F8C15847E0FCCF6F49DFF9C35A4ADFFFD97E4BDFFFDF884DE0FFDF884EDFFDD37650DFEDA63451E0FAC55D53DFF5B54454DFF8C055
55E0FCCE6C57E0FCCE6D58E0FAC8635ADFF0AB365BE0FAC7625CDFF5B94B5EE0F4B4435FDFFBCC6961DFF5BD5462E0F5B94B64E0F8C55F65E0F0AD3A
66E0F0AE3C68DFFBCF7069DFF6BF566BDFF4B94D6DE0F5BF576EE0EFAA356FE0F8C96870E0F3BE5972DFEFB14373DFE59E2E75E0D4882376E0D18522
78E0C0701A79E0CE81207BE0C77A1E7CE0BC6C187DE0CA7D1F7FE0EDB24880E0EFBA5581E0CF842283DFEAAC3E85E0E19D3186DFEEBD5C87DFE5A437
88DFCA852E8AE0EFC4678CDFD9942A8DE0E5AE4A8FE0F1CF7C90DFECBF6291DFEEC87193E0EFCE7C94E0E9BC5E96E0EDCA7797DFE2A73E99E0E2A841
9AE0E4B04F9CE0BB721E9CE0BB721E9EE0DB9F379FE0E2B356A1E0DDA43EA3DFDFAF51A4E0E6C87BA5DFE3BE6AA6DFDBA746A9DFDFB864AAE0D69B35
ABE0D49931ACE0D39731AEE0D49E3FAFE0CA8E2FB0DFD29F43B2E0D09835B3E0D3A449B5DFBE7F25B6E0CF9C3FB8E0D0A34CB9E0D0A550BBE0CA9639
BCE0CA993FBDE0CB9F4ABFE0C6943AC0DFC28B2DC2DFBF882BC3E0BF882BC4DFBD8629C6E0BF913CC7E0C09848C9E0B8862FCADFB98934CCE0B78B3A
CDE0B89348CFDFB28736D0DFB1883BD1E0A87B2DD2DFAB8134D4DFA17B34D6E0A2813FD7E09F7A34D9DF9F7F3FDAE09F7F3EDBE09E7E3DDDE0997028
DEE098712AE0DF926822E1DF8C611FE2E08C611FE4E0926B26E6E08B601FE7E0875D1EE8E093702FEAE0916D2BEBE093773CECE0937940EEE0907338
EFE08F7034F1DF8C6C2FF2E08C6D32F4DF8B6E34F5E08B6F35F6E0896A2FF8E08A713BF9E0896D36FBE089723FFDDF887444FEE0887445FFDF836730
00E1E8B14A01E1E9B65303E1ECC16405E1E8B24D06E1E8B04907E1E7AD4409E2E2A43A0AE1E2A53B0CE1CF8C310DE1D999360EE1E6AD450FE1E5AB43
11E1C17B2A12E1C37E2B14E1C9852E16E1DA9A3617E1E2A43A19E1D3913219E1D391321BE2E9B5521CE1E9B5511EE1E7AC411FE1EAB65120E1E9B24B
22E1E9B24C23E1ECBF6025E1E6AA4026E1E5A83E28E1E6A93D29E1E7AD432BE1EBBB5A2CE1EEC4682DE1EAB7552FE1E9AA3C31E1F2C36232E1F3C362
33E1F4C46335E1ECAC3D36E1F7CB6C37E1F1B64939E1F7C8673AE1F3BC543BE1EBA6343EE1FACC6B3FE1F9C86540E1E8A53942E1F3B94E43E1F6BE54
44E1F6BC5046E1F6BF5647E1F6BD5149E1F6BC4E4AE1F1AE3A4CE1F9C45D4DE1FED6794FE1FBCC694FE1FBCC6951E1FDD27452E1F8C25854E1F7C057
55E1F7BD5157E1F9C35A58E1F6BA4C5AE1FBCC695CE1FAC9665CE1FAC9665EE1F5B84860E1FAC96660E2F9C96562E1F9C86463E1F8C35C65E1E29E37
66E1DF962C68E1F9CA676AE1F2B4456BE1F4BB506CE1F5C0586EE1EDAC3C6FE1F4BD5571E1F4C05972E1F1B64973E1F0B44575E1E0972976E1CC7E1F
77E1B5621579E1C87A1E7AE1E7A12F7CE1E0982A7DE1DE972D7EE1DE972A81E1F0BD5982E1EBAD3E83E1EEBB5884E1E6A33186E1E5A33487E1EFBF5F
89E1EEC46A8AE1E4A73D8BE1D996308DE1EDC0638EE1E6AB4190E1F4DA8F91E1EECA7493E1EABC5E94E1E8B95996E1E6B24F97E1E3AE4B98E1DB9B32
9AE1EAC6729CE1B267189DE1C27B209EE1DA9C34A0E2DDA948A1E1DFAD4DA2E1E0AF51A4E1E5C575A5E1E6C97EA6E1D69C38A8E1DBAB4EAAE1CA8A2A
ABE1D7A344ACE1D49831AEE1D39D3CAFE1D39E3DB1E1D19C3DB2E1D4A54CB3E1CE9431B5E1D0A046B7E1C58B2CB8E1CC9A3FB9E1CFA550BAE1CB993D
BCE1C89538BEE1C89A44BFE1C99F4BC1E1C4943BC2E1C08C30C3E1BF8D35C5E1BC8930C6E1C09542C7E1B47E29C9E1B07D2BCAE1BC974BCBE1B78C3A
CEE1B38C40CFE1B0873AD0E1AE873CD2E1916223D3E19D7229D4E1A17A31D6E1A07B35D7E1A07B35D8E1A07D3ADAE19E7A35DBE19E7C39DDE19B7631
DEE1997028E0E1987431E1E1916622E3E18C611FE4E18F6420E5E1926924E7E18B611FE9E1926F2EEAE1926E2DEBE1906B28ECE193773CEEE1917438
F0E18F6F33F0E18F6F33F2E18D6F33F3E18C6D30F5E18E753FF6E18C713AF8E188672AFAE1896E37FBE1896F39FCE188703BFDE1866B34FFE187703D
00E3ECC06302E2EBBD5F03E2EAB95704E2E8B34E05E3E7AF4607E3E6AD4409E2E2A43A0AE3D18F320BE2D08E310DE2E9B7540EE3C8842E10E2C27C2B
11E3CB882F12E2C9852E14E2DE9F3816E3E4A73D16E3E4A73D18E3CD8A301AE2D595351BE2E9B5521DE3EAB5501EE3E9B34C1FE2E9B24B21E3ECBE5E
22E3EBB95724E2E6AA3F25E3D5953526E2D5943528E3ECBF602AE3EEC2662BE3ECBC5C2CE2EBBB592DE2EBBA582FE2EAB55131E2EFBC5732E3EEB852
33E3EEB85035E2EDB04236E2F4C36038E3F1B95139E2F2B94D3BE3F7C8663CE3F4BE563DE2F0B2443FE2F6C15940E3F5BF5642E2F2B24043E2F4B84B
45E3F3B44346E2F4B94D47E3F2B03E48E3F5B84A4AE2FAC8624CE2EEAA384CE3F4B4434EE2F8C25850E2F8C66451E3F5BA4C53E2F9C66054E3F1AF3C
56E3F5BF5A57E2F2B13F58E3F7C35C5AE3FACA675BE2F4B6455CE2F1AC355EE2F4B94C5FE3F6BD5261E3F6C05862E2F7C05663E3FDD77E65E3F8C662
67E2C87B2468E3DA902A69E2E49B2B6BE2F5BE556CE2EFAC386EE2F6C7686FE3F6C66370E2F7C76572E2EBAA3A73E3F1B74C75E3F2BA5176E2D08524
78E3E7A43679E2C2731B7BE3CC7F207CE2E6A02D7DE3C2741C7FE2E29F3280E3E8AC4282E3ECB14783E2EDB74F84E2EBAF4386E2F4D17C87E3E9AF46
89E2D4902F8AE3D68F288CE2E6A93C8DE2E4A5398EE2E7AD4490E3EEC87191E3EECB7793E2EECB7894E3E8B85996E2E9BD6297E3DD9E3298E3DFA33A
9AE2E4B3559CE3B469199DE2D593299EE2CF8E2CA0E3DFAA48A1E3DEAC4DA2E3CF902DA4E3E1B760A5E2DFB45BA6E3DAA442A8E3D1932EA9E2D39834
ABE3D6A03EACE3D6A141AEE2D49D3BAFE3D3A043B1E2CF9430B2E3CC912EB3E2D2A247B5E2CE9737B6E3CC9535B8E2CC9A3DB9E3CB973ABBE3C08527
BCE2C69338BEE3CBA454BFE3BA812AC0E2C69842C2E3C18E34C3E3C39A49C4E2C5A054C6E2BA8832C8E2BF9D53C9E2BD984CCAE2BB9549CCE2B8944B
CDE3B69754CEE2B59855D0E3A98946D2E288551AD3E28D5C1DD4E2A0782FD6E3A27F3AD7E29F7830D8E29E762EDAE2A0803EDCE29E7B38DDE39E7C3A
DEE39F8042DFE39B7530E1E3986F28E3E2936922E4E3936922E5E38D611FE7E3906622E8E28B611FE9E38B611FEBE3916C2AECE3926F2FEEE3927438
EFE3947B44F1E3907134F2E38D6B2AF4E38E6F32F5E38D6D30F6E38C6D31F8E38C723AFAE389682BFAE389682BFCE38A713CFEE288713EFFE3897442
00E4EAB95802E4E8B14A03E4E7B04804E4E7AE4506E4E4A73D07E4DE9F3808E4D998350AE4DEA13B0BE4E9B34D0DE4C6812D0EE4C47F2C10E4CE8B30
11E4CD8B3013E4DE9F3814E4E3A53B16E4D3923317E4CE8C3018E4D797361AE4E8B0481BE4E7AC411DE4E9B34D1EE4ECBE5E20E4ECBD5D21E4EBB956
22E4E8AE4423E4E7AD4525E4E4A83E27E4EDC06328E4EEC46929E4EDC2652BE4EBB9562CE4EBBB5A2DE4EBBA582FE4E7AB4130E4E9B44E32E4EBB54D
33E4EDB54D34E4EFBA5536E4EFB85038E4EFB34639E4F4C3603BE4F1B84C3CE4F2BA503DE4F3BB513FE4F5BF5840E4F6C25C42E4F6C05843E4F5BD52
45E4ECAB3E46E4F7C25B47E4F5BB4F49E4CF83244AE4E9A2324BE4F2B1404DE4F2B3444FE4F2B34450E4EFAA3651E4F6BD5252E4FCD07054E4FAC966
56E4F7C05757E4F8C45D59E4F2B3425AE4FBCE6D5BE4FACC6B5DE4F8C45E5EE4FBD07260E4FBD17261E4F9C96562E4F7C45F64E4F5BE5465E4F7C560
67E4F4BB5068E4E8A33469E4D082216BE4D78D276CE4EEAD3B6EE4E7A12F6FE4ECAC3E71E4F3BC5472E4F2BB5273E4EDB04574E4F5C56276E4F3C25F
78E4EEB64D7AE4DC93287BE4CF84227CE4C1721B7DE4BE6F1A7FE4E7AA4180E4ECB34B82E4F3CB7083E4F1C46585E4E2A13686E4E7AC4387E4F0C76C
89E4E5A6398AE4CE8B318BE4E2A0328DE4DF9D308FE4E4A83C90E4E6AE4692E4EABF6493E4EAC06694E4EAC16795E4E3AC4897E4E8BF6699E4E3B355
9AE4CF8A259BE4D7962C9CE4D5932A9EE4E4BB639FE4DDA33CA1E4D99C34A2E4E5C474A3E4DDAB4CA5E4D89D37A6E4DAA545A8E4D79F3BAAE4DAAC52
ABE4DBB059ADE4D39F40AEE4CA8D2CAFE4D29D3EB1E4C28327B2E4C38527B4E4D2A855B5E4CF9D41B6E4D2AB58B7E4CFA34CB9E4C38827BAE4C79133
BCE4CBA14DBEE4CBA657BFE4C59740C1E4C49945C1E4C49945C3E4C39C4DC5E4C19C4FC6E4B6832EC7E4B6842FC9E4BB964BCAE4BA9850CCE4B69753
CDE4B08B42CFE4986721D0E4A47A30D2E4A98C4CD3E4956825D4E48C5B1CD6E4A3813ED7E4A38340D8E4A17D38DAE49E772FDBE4A07D3ADDE49F7D3B
DEE49E7D3BE0E49B7530E1E4987027E2E4986F27E4E4916622E6E48D621FE7E4906621E8E48F6522EAE48A601FEBE4855A1DEDE4927131EEE4916C2A
EFE4927437F1E492753AF2E4907032F3E48D6A29F5E48E6F33F7E48C6B2EF8E48F7844F9E48D743EFBE4896A2FFCE488672AFEE4896D35FFE489703B
00E5E8B34E02E5E7AE4503E5E8B24B05E6DB9B3606E5DE9F3807E5D3923308E5D594340AE6D08E320BE5D493330CE5C4802C0EE6CF8C3110E5CF8D31
11E5DD9E3813E5E3A53B14E5E0A23915E5D3913317E6E9B65318E5E9B6531AE6E9B44F1BE5E9B44F1DE5ECBD5E1EE5EAB7531FE5ECBC5C21E6E7AC41
22E5E7AD4323E5D9983625E6EBB95726E5ECBC5C28E6EDC06329E5EDBF602AE5EBBB5A2CE5EAB6522EE5EAB5502FE6ECBC5C31E5EFC97132E5E6AC45
33E5EDBA5635E6E7A93D37E5F2C36337E5F2C36339E5E4A2383AE6F3C3603CE5F3BE573DE5F8CE713FE5F7C96740E5EAA83B42E5F5C15A43E5EEAB39
45E5F1B13F45E5F1B13F47E5F1B34549E5F7C6644AE5F0B1434BE5EDA8354DE6FACF724EE6FCD27550E6FACC6A51E6F0B14252E5F1AE3B54E5F5BB4F
55E6FACB6A57E5F9CC6C58E6F9CC6C5AE5F7C1595BE5F9C8645DE6FCD2765EE6FEDB8460E5FBCF7061E5F8C76462E6F1AF3B64E5F2B74B65E5F7C560
67E6F7C76568E5F2BA516AE5E7A1306BE5D386236DE6D386236DE5D58B2A70E5EDAB3971E5EDAA3672E6EEAF3F73E6F0B64B75E5F4C46276E5EAA93C
78E5CE82217AE5C97C1F7AE6E3A1377CE5EEBA577DE6ECB1477FE6EFBB5680E5E8A93D82E5DD9F3E83E6EAB14885E6EAB14886E5EBB44C88E6E6A83D
88E5E7AC438BE5E4A63A8CE6E7AF478DE5DF9C2F8EE5E1A03490E5ECC46C91E5EFCE7B93E6E9BB5F94E6E6B35295E5E2A83F97E6E7BD6398E5DB9A2F
9AE6DFA43B9BE5D28E279DE5E1B0509EE5DCA23DA0E5DEAD4EA1E5E2B962A3E5DDAB4CA3E5DDAB4CA5E5D2942DA7E5D39630A8E5D69F3DA9E5D6A142
ABE6DAB25CACE5D29732AEE6D4A54BAFE6C88D2FB1E5C48628B2E6C38526B3E5D09E42B5E5D3AB59B6E6D0A44FB8E6C58E33B9E6C08629BBE6C99C45
BCE5C89840BDE5CEAF66BFE5C5963FC1E5C2923AC2E5BF8F39C3E5C0923CC4E6BD903CC6E6BC9445C8E5BA9447C9E5B78D3DCAE5B58B3CCCE5AB7D2E
CDE6A98034CFE5A17226D0E5966622D1E5A6813AD3E5AA9054D4E6A88B4DD6E68B591CD7E6986B24D9E5A17D38DAE5A17F3BDCE59F7D39DDE69F7C38
DEE59F7E3DDFE59E7E3DE1E59B752FE3E6997129E4E5987432E5E5916622E7E58D621FE8E5906621EAE594702EEBE694712FECE5855A1DEEE5927030
EFE5916F2EF1E6927235F3E5907033F3E5907033F5E58E6E30F7E68D6C2EF8E58C6D31FAE58D743EFBE58C7037FCE58A6B2FFDE5886629FFE5896F38
00E7E7AF4701E7EAB85503E6E6AD4404E7DA9A3606E6CF8D3107E7E6AD4409E7CE8B300AE7C27C2B0BE7C4802C0DE7CE8B300FE7E0A13910E7DFA038
11E6DFA03813E7D3923314E7D3913315E7DA9B3817E7E8AF4718E7E7AC411AE7EAB5511BE7EBBB5A1CE7EAB6531EE7EAB75420E7E7AB3F21E7DEA039
22E7E4A73C23E7E8AF4725E7EEC46926E6EEC36728E7EBB9562AE7ECBE5F2BE7EAB6522CE7E9B4502DE7E8B0482FE6ECBC5C31E6EAB65232E6EDC063
34E7EDC16435E7E8B65836E7EDBE5F38E6EFB85039E7ECB0433AE7F0BC563CE6F5C7663EE7F4C25E3FE7F3C05B40E7F2BA5042E7F2BA4F43E7F4BF57
44E7F2B94D45E7F2B84D47E7F8CB6A48E7F7C5604AE7EDAE404CE7FDDA824DE7F7C45E4EE6FCD27550E7FCD37751E7F6C05752E7E8A84254E7F4BA4D
56E7FBD17457E7F3B74959E7F9CA685AE7F8C8645BE7FACF715DE7FCD4785EE7F7C55F60E6FDD88061E7F9CB6A62E7F9CB6A63E7FAD17565E7F8C968
66E7F8CB6B68E7EEAB3869E6ECA6326BE7D68B246CE7CC7F216DE7E7A1316FE6D2862470E7E39D3072E7F3BF5974E7E7A84075E7EBAB3A76E7F2C260
77E7F0B85079E7EFB7507BE6F0BA547CE7EAAB3D7EE7EBB0447EE7EBB04481E7ECB34A81E7ECB34A83E6EAB14884E7E9AF4486E7E9B24B87E7E1A033
89E6E6AC468AE6BF731C8CE6E7AF478DE7E3A4368FE7E3A73E90E7E8B95B91E7E2A73D92E7E8B85895E7E3AE4996E7E8BF6697E6E7BD6399E7E3B151
9AE6DFA43B9BE7DFA6409DE6DCA4419EE7E7C6769FE7DEAB4BA1E7C58122A2E7C48226A4E7DCAB4EA5E7D59830A6E6D79F3BA8E7D4972FAAE7D19630
ABE7D39934ADE7D29A36AEE7CF9532AFE7CA8F2FB0E6D09A38B2E7C98D29B4E7B67824B5E7CC9B40B6E7CD9C41B8E7C89336BAE7CFAF64BAE7CFAF64
BCE6D0B672BDE7C8A04EBFE7C59A47C0E7C1913AC2E7BC8932C3E6C29C4EC5E7BA8D39C6E6BC9445C8E7B79145C9E7B28737CBE7A77828CCE7A47628
CDE6A98034CEE7AA8238D0E7A57729D1E69B6C24D3E7A68138D4E6A88B4DD6E78D5C1DD7E78C5B1CD9E7A27E38DAE7A27E39DBE7A07A32DDE79F7932
DEE79F7C38E0E79F7F3EE1E69F8346E2E79F8346E4E799722BE5E7966C25E7E7916622E8E7946A22EAE78F6520EBE78D6321ECE7957130EEE784591C
EFE7916B29F1E7927030F2E7927234F4E793783FF5E791753CF6E7907338F8E78C6929F9E78D6E32FAE78C6D30FCE68C723BFEE688682CFFE788682B
00E8EBBA5901E8E6AC4203E8DB9B3705E9E8B45005E8DD9E3807E8E4A83F09E8C17B2A0AE8C27D2B0CE8CD8A300DE8D594340EE8DFA0380FE8DD9E38
11E8DB9B3612E9D7973514E8DB9C3815E9E8AF4717E8E7AC4118E8E9B34E1AE8EBBA581BE8EAB7531CE8EBB9571EE9E7AA3F20E8E0A23A20E8E0A23A
22E9E8AF4724E8EEC46925E8EBBA5826E8EEC46928E9EDBF612AE8E9B44E2AE8E9B44E2DE8EBBA592DE8EBBA592FE8EBBA5930E9EDC06232E8EDC165
34E8EBBB5A35E8EDC06336E8E8B14B37E9ECBD5E39E9F0C5683BE8E09E363BE8E09E363DE8F1BC573EE8F4C56340E8F4C25E42E8F1B84D43E8F0B64C
44E8EAAA3E46E9F4C05947E8F3BA5048E8F7C7644AE8FBD3784CE8CB812A4DE8F0B64D4FE8E6A33A50E8EFAC3851E8F1B13E53E8FBD17454E9F1B345
55E8F6C25B57E8F8C86658E8F7C6615AE8FCD77D5BE8FACE6E5DE8F2B5475EE8FFDF8C60E8F6C25B61E8F7C56062E8F8CB6A64E8DD952C66E8F7C865
67E8F8CB6C68E8F1B74D69E8CE82236BE9C4741C6CE8EEAC3A6EE8CC7F206FE8BE6E1A71E8DE952972E8EDAE4073E8F5C86A75E8E7A23176E9EAA836
77E8F0BA5279E8EBAB3D7AE8E6A83E7CE8ECB1457EE8F2C6687FE8ECB65080E8E9AC4081E8E3A03383E8F1C76C85E8E9AE4386E8E7A93C88E8EBB754
89E8E5A9408AE8CA81218BE8BF731C8DE8DDA13F8EE8DA972E90E8E5AE4891E8E6B24F93E8E3A94094E8DE9F3496E8DEA03497E8E4B25199E8CA882C
99E8CA882C9CE8DFAB489DE8E3B75D9EE8DFAE4FA0E8CA8829A1E8DBA33EA2E8DCAA4AA3E8D3952EA6E8DBAB4FA7E8D9A84CA8E8D49B36A9E8C88827
ABE8D29B38ADE8D6AB53AEE9D3A349AFE8D3A449B1E8C28425B2E9C89135B4E8CFA34CB5E8CC983AB6E8CC9C42B8E8C48B2BB9E9CDA95BBBE8CAA14F
BCE8C6973FBDE8C69943BFE8C19544C0E8C49E4FC1E8BF903AC3E9BE9749C5E9B28230C6E8B68A39C8E89A6520C9E9AA7B2ACAE8AC8133CCE89F6E24
CDE8A87B2CCFE8AA863ED0E8A77B2DD2E8976621D3E8A58039D4E8A98946D5E8A57E36D7E887551AD9E89D7229DAE8A17B33DBE8A3823FDDE8A38545
DFE8A07E3BE0E89E7934E1E89F8040E2E99F8041E4E89A752FE5E899732CE7E8987533E8E8916622EAE9946A22EBE98D621FEDE8957230EEE88A601F
EFE884591CF0E8916B2AF2E9926E2DF4E892753AF5E8937940F6E891743AF8E9907338FAE88D6E32FBE88C6C2FFCE88C6D32FDE8907B48FFE88B6E34
00EADE9F3802EAD4933303EADFA13B04E9E0A23B06E9E3A83F07EAC27D2B08E9C17C2A0AE9C27C2B0CE9D897350CEADC9D370EEAE3A53A10EAD49233
11EAD9983512EADD9F3914EAE8AF4615EAE7AC4117E9E9B34D18EAEAB75319E9EBB8551BEAEBB8551DE9EAB8551EEAE4A83F1FEAD9993621E9E7AD42
22E9E8AF4723EAEDC26525EAECBE5F27EAECBC5C28EAEAB65129E9EAB7532BEAE8AF482CEAEDC2652DEAEFC8702FEAEDC26630E9EDC06232EAEDC062
33EAEDC26635EAE6A93D36EAEBBD5F37E9ECBD5E39EAEAB6523BEAE8AE463CE9E8A93B3DEAEEB74F3FE9F0BA5240E9F4C66642EAF3C15D43EAF5C868
44E9F7CD7145E9F7CC6E47E9F0B54A49E9F3BB504AEAF4C05A4BE9F3BB514DE9EFAD394EE9E7A02F50EAE6A13351EAEDB95B53EAEDAB3B54E9F1B345
56E9F8CB6A57E9FBD37859EAF9CE705AE9F8C8655CE9F9CD6E5CE9F9CD6E5EEAF9CD6F60E9F5C15A61EAF6C76562EAF1B44764EAE7A33665EAF2B94E
67EAF9D07468E9F0B34569EAEDAF426BEAE39C2D6DE9E9A32F6EE9DA90286FE9CF832270E9BD6D1972E9DF972A74EACA7E2175EAE49E2C76EAE29B2C
78EAE19F3679E9F2C5677BE9EBAE417CE9EAAC3F7DEAE2A1357FEAAD5B1380EAE9AC3E82E9D68F2683EAE9AE4385EAEBB95886EAF1CC7687EAEDBF60
89EAEFCD7C8AE9C980218CEAC57C208DEAC0761E8EEAC8802190EADA9A3391EAE1A53D93EAE5B65994E9E2AB4596EAC07B2797EADFA84598EAE3B355
9AE9E5BB629BEAD899309DE9E3B8609EEAE5C270A0EADCA846A1EADAA13CA2EADBA94CA4EADDB35BA6EAD59B34A7EAD9AD55A8EAD49B36A9EACF9431
ABEAD29B39ACE9CD9333AEEAB97922AFE9CB9130B0E9CB9333B2EABE8125B3EAC38829B5EACA9435B6EAC48C30B8E9CB9F49B9E9CDA95BBAEAC18B30
BCE9C18D34BEEAC2933CBFEAC39A49C0EABC8A33C1EABC8C36C3E9BE9749C4EAA36C22C6EAA67428C8EAAD8030C9EAAE8538CAEAA47326CCEAAA7D2D
CEEA9D6C24CEEA9D6C24D0EAA98035D1EAA98136D3EA9F7025D4E9A47A30D6EAA4792DD8E989561BD9EA8B591CDAEA91611FDCEA9F752BDDEAA3823F
DEE9A28140E0E9A18141E1E99E7B37E3EAA08142E4EA9D7B39E5E99A742FE7E9946B25E9E9906622EAE9946A22EBEA946A23EDEA8E6320EEE9957230
EFEA957130F0EA8C6321F2E9926E2DF4E9916F2EF5EA906C2AF6EA93763BF8EA917338F9EA907135FAEA8D6A29FCEA8E6F33FEEA8C6D30FFEA8F7843
00EBD08E3101EBD6953403EBE8B04905EBC6812D05EBC6812D07EBC37E2B09EBC8852E0AEBDE9E380CEBDD9D370DEBE3A53A0EEBD797350FEBD49233
11EBDEA03A13EBE8AF4614EBE7AC4115EBE9B34C17EBEAB55118EBEAB7531AEBEAB8551BEBEBB9571DEBE5AA421EEBD696351FEBE5A83C21EBECBF60
22EBEFC66D23EBEDC26525EBEBB95827EBEAB75328EBECBE5F2AEBE9B34C2AEBE9B34C2CEBEFC76E2EEBEAB7542FEBECBC5C30EBECBE5F31EBEDC062
33EBEEC56C34EBE6AD4536EBEBBB5A37EBE9B34D39EBEBBC5C3AEBEDC2653BEBE8B4513DEBEFBF5E3FEBEFBC5840EBF4CC7242EBF5CA6D43EBEFB74E
44EBF1BC5646EBF8D17847EBF3C05C48EBF0B64A4AEBF5C4614BEBF5C5624DEBF3BD554EEBFAD37950EBF6C46051EBFAD47A53EBF6C66354EBF6C561
55EBF6C76457EBF5C15B58EBF6C66259EBF7C9695BEBF3BC535CEBF6C6635EEBE8A43660EBF6C76561EBF3BB5163EBECA83464EBF0B44665EBF2BD57
66EBF5C46068EBF5C4616AEBE6A1306BEBD990286CEBD489246EEBB968186FEBC5771D70EBD88F2672EBBE6E1A73EBC1731C74EBD58B2577EBD48A25
78EBB8691879EBB565177AEBAA58127CEBBD6E1A7DEBD28A287FEBCC822380EBD9952D82EBE9B04783EBF2CF7A84EBECBC5B85EBEDBD5D88EBD38D27
89EBBC711D8AEBC57E278CEBBB6F1B8DEBA959138EEBCC862690EBE1A23691EBDDA03792EBDC9E3694EBDEA33C95EBCA842497EBC57F2298EBE4B75B
9AEBE2B4589BEBE0AF509CEBCE8D2C9EEBDCA94AA0EBD39631A1EBD0922EA3EBD79E3AA4EBD9A646A5EBD49C39A7EBD69F3DA8EBD49D3BAAEBC88A2A
ABEBC18125ACEBB16D1CAEEBC58728AFEBD09F42B1EBCA9539B3EBAC6B1DB4EBB37420B5EBBC8128B7EBC0882CB8EBC69D51B9EBAC7024BBEBA4651C
BCEBBF8A31BDEBBC872DBFEBBC8E3BC0EBBB9143C2EB9D631DC4EBAF7F2EC4EBAF7F2EC6EBA87727C8EBB18A40C9EBAD8131CAEBA97C2DCBEBAB7E2D
CDEBAA7E2ECFEBA67829D0EBA97E31D1EBAA8238D3EBA67B2DD4EB9C6C23D6EBA7833CD7EBA67F37D8EBAA9053DAEB8F5E1EDBEB946521DDEBA48544
DEEBA27E39E0EB9F7A33E1EB9F7A35E2EBA18445E4EBA08243E5EB9D7C3AE7EB9A732DE9EB936924EAEB987533EBEB906622EDEB8D621FEEEB8D6320
EFEB8E6421F1EB8E6522F2EB875C1DF4EB93702FF5EB926E2DF6EB906A27F8EB947C46FAEB907033FBEB8D6A2AFCEB8E6D2FFDEB8E6E31FFEB8C6D31
00EDE6AD4402EDCF8D3103ECD3923304EDC5802C06ECC17B2A07EDCA872F09ECDFA0380AECDA9B360BEDE4A63B0CEDD898360EEDDA9A360FECDA9A36
11EDE8AF4612ECE8AF4614EDEAB75415EDE9B34E17EDE8B14A18ECEAB55019EDEBBA581BEDE5A93F1DEDE1A33B1EECE1A33A1FEDEDC06221EDEDBF61
22EDEDC06224ECECBD5D25ECECBB5B26EDEAB55028ECE9B34D29ECE8AF472AEDEFC76D2CEDE5A9402EECEBBA582FEDEDC16431EDEDC26632EDEBBB5A
33EDE6AA3E35ECEBBB5A36ECE9B34D37EDE9B55139EDECBD5E3AECECBE5F3CEDECBF613DECEFC66B3FECE9AE4440ECEBB04442ECEDB44943EDEFBC58
45ECF1BF5A46ECF1BD5847ECF0B74D49EDF0B74D4AEDF1BB544BECF4C4614DEDF7CD714FECF5C46050EDF4C25F51EDF3C05A53ECF4C15B54ECF3BC53
55ECF6C66457ECF4C05A58ECF1B3455AECF4C3605BECF3BB515CECE9A6385EEDEFB1445FECE49F3261ECCB802562ECD28D3263ECEAAD4665ECF3BD55
66EDCD802168ECF1B94E69EDDB92286BECD58B256CECE5A2356EEDC3761F6FEDC3761D71ECEBAC3F72ECE5A02E74ECE7A43675ECCF862676ECEBB149
78ECDA932A79EDD491347BEDECB64E7CEDEBB6527DEDD28C2A7FECCF852380ECC97E2182EDE9BB6183EDCD852584EDC87E2186EDE19E3088EDD79229
89EDD38E2A8AEDC47A208BEDD58F288DEDCA83238EECD7932990ECC9842891ECD5912993EDC27A2094EDCA852496ECC8822397ECC57F2298EDD89E3D
9AEDC380269BECDA9E359CECE0B0529EECD79A319FECDDAB4DA1EDD8A240A3ECD39834A4EDD49832A6ECD8A74AA7ECD6A141A8ECD4A142A9ECCE922E
ABEDCE932EADECC88A28AEECC5892AB0EDC2872AB1ECC08327B2EDC58A29B4EDA7661BB5EDB27421B7EDB27725B8EDB37823B9EDB98027BAEDB98430
BCEDB27A25BDEDB37C27BFEDB17C2AC0EDA06820C2ECA77327C3ECA57225C5ECB28A3DC6EDB38C41C7ECA87727C9EDB18C43CBECAA7B2ACCECA87829
CDECAB7E2FCFEDA87B2BD0EDA47426D1EDAA8238D3EDA98238D4ECA27427D6ED976621D7ECA68139D8EDA98846DAEC8F5F1FDBEC8C5B1CDDECA3813E
DFECA17D37E0EC9F752CE1EC9E772EE2ECA07D3AE4EC9F7D3BE5ECA08243E7EC9E8143E8ED9E8042EAED9A7632EBEC987533EDEC946A23EEEC8E621F
F0ED8D621FF1ED8E6421F2ED94702FF4EC8A6120F5EC93702FF6ED93702FF8ED906A27F9ED927437FBEC907033FCEC8E6D2EFEED8F7034FFEC8D6F33
00EEE5AA4201EECE8B3103EEC6812C04EEC07A2A06EECD8A3007EDCA872F09EEE2A33A0AEEE4A83D0CEED18E320DEED999360EEEDFA23B10EEE8AF46
11EEE7AC4113EEEAB75414EEE9B34D15EEEAB85417EEEBB85618EEEBBA581AEEE5A93E1BEED594351CEEE5A83E1EEEEBB9581FEEEEC36721EEEDC164
22EEEBBA5823EEEBB95725EEEAB55027EEE7AB4028EEE8B0492AEEEFC8702BEEE8AF472CEEEEC4682DEEE9B24B2FEEEDC06331EEEFC97132EEE6AB42
33EEE8B24B34EEEBBA5A36EEEBBA5938EEECC06339EEEBBC5C3BEEEBBA593CEEEABB5B3EEEECBE603FEEEBBD5E40EEE8B14A42EEEDB95443EEEDB852
45EEEFBC5846EEEEB74F47EEF0BC5749EEF0BC574AEEF6CD734BEEEEB3464DEEF3C15E4FEEF4C5634FEEF4C56352EEEBAB3B52EEEBAB3B54EEE6A335
56EEF2BD5756EEF2BD5759EEE8A73A5AEEF4C15C5BEEF7CD705CEEF5C5645EEEECAD3E60EEEBAE4561EEDE983063EEC3751D63EEC3751D65EEDF982D
66EED68D2968EEEAA6346AEEDA932B6BEEDA91286CEED489256DEED8912B6FEED9922C70EED8922C72EEE5A13274EED5913274EED5913276EEE2A848
78EECB812279EEE5A2327BEEDD9B337CEEE8AB3E7EEEE4A1317FEEE7AD4480EEECBB5A81EEE8AD4283EEE9B45084EEE3A23586EEEDC26688EDD79229
89EDD38E2A8AEECB83238CEEC57D218DEEB96E1B8FEEC0781F90EEDD9B2D91EECE892592EEC7802294EEBE761F95EEBF771F97EEA3571398EECB8929
9AEEAF66199BEED3993A9CEEDBA33D9EEED79B32A0EECC8D2DA1EED89F3BA2EED7A13FA4EED69F3DA5EDCC8D2AA6EED0932EA8EECC9437AAEECE9533
ABEED2A043ADEECF9B3CAEEED09F44AFEEC68E32B1EEBC8027B2EEB47723B3EEB07324B5EEB27421B6EEAF7221B8EEBA8127B9EEA2641EBBEEAE7625
BCEEB98835BDEEBB9040BFEEA56F23C0EEA67225C2EEAF7D2AC3EEAE7D2BC4EEA8772AC6EEB08536C8EEA77627C9EEAD7F2ECAEEB18B41CBEEAD8031
CDEEAA7B29CEEEAB7F31D0EEA97C2CD1EE9D6D24D3EEA98136D5EDA47627D6EEA27326D7EE966520D9EEA88541DAEEA58038DCEE88561ADDEE8D5C1D
DFEEA48341E0EEA27E39E1EEA17D38E2EEA17D39E4EDA18344E6EE9E7B37E7EE9F8141E8EE9E7D3CEAEE997129EBEE9A7733ECEE916724EEEE906622
EFEE946A23F1EE8D621FF2EE8E6421F3EE94702EF5EE895E1EF6EE875C1EF8EE926F2FFAEE927336FBEE917234FCEE937840FEEE907338FFEE8F6F32
00F0C17B2A01EFC17B2A03EFC17B2A05F0DD9E3706EFDC9D3707EFDA9B3608F0E4A83E0AEFD796350BEFD08E310DEFE0A23B0EF0E8AF460FEFE8AF46
11EFE9B24B13F0EBB85514EFEAB85515EFE9B34E17EFEBB95818EFE6AA3F1AEFD796351BEFE5AA411CF0EAB6521EF0EBBB5A20EFEEC46A21EFEBBB5A
22F0ECBD5D24EFEBB95625EFE9B44E26EFE9B34D28F0EFC86F2AF0E9B44F2BF0EBBA582CF0EDBF612EEFEDBF612FEFEBBB5A30EFEDC06332EFDFA23D
33EFEAB85534EFE9B34D36EFE8B14938F0EAB65339F0EAB8563AEFEBBC5D3CEFE1A6413DEFEBBC5C3FF0E8B34F40EFE9B45042F0ECC06443EFECBA57
44EFE6A83B46F0EEBE5C47EFF1C56749F0E8AA3F4AEFEEB74E4CEFF2C15E4DEFF1BE594EEFF2BF5C50EFF1BD5851EFF6CB6F53EFF0B74D54EFEEB54B
55F0F2C05B57EFE09B3258EFDC962D59EFD288255BEFEAA6335CF0ECAC3B5EF0E39F335FEFE19A2C61EFF2C16163EFF0BA5464EFEBAE4465EFE9AA3E
66F0F5CC7068EFDC99356AF0F0BB566BEFE49E2E6CEFDD962D6EF0D389256FEFE5A23671F0EDB64E72EFF1C05E73EFEEB95274F0E5A13176F0D79534
77F0D08C3179EFE29E2F7BEFEDB9557CEFECB6507DEFF1C86E7FEFEDBC5A81EFE8AF4681EFE8AF4683EFEBBC5B85F0E9B65386F0E8B34F87EFE0A035
89F0E0A53F8AF0AC5E158CEFC47C218DEFC47C218EEFC67F2290F0BF771F91F0BC741E93F0AE631794F0B1671995EFBD751E97F0D3942F98EFD99D39
9AF0B8721F9CEFD395309DEFCE8D299EF0CF91309FF0AC6519A1EFD69E3AA3F0C3842AA4EFD29B3CA6F0AF6C1EA7EFBD7D24A8EFBD7C23AAEFD2A44D
ABEFCD9B41ACEFCF9B3BAEF0CA9335AFEFD3AF60B1EFC08529B2EFC48C30B4EFA6661CB5F0A96C1FB7F0915015B8EFA86B1FB9EF9D5F1BBBEFC09749
BCF09A611FBDEF9E651FBFEFAE7B29C1EFA06A22C2F0A36E24C3EFAD7B28C4EFB38B3FC6EFA87628C7F0AC7B2BC9F0A9782ACBEFAA7C2CCCF0AC7E2D
CDEFA97A2ACEEFA97A29D0F0A97B2AD2F0A37326D2EFA87A2AD4EFA98238D6EFA77C2ED7EF9E6E24D9EFA68038DAEFA47A2FDBEFA98B4ADDEF88561B
DEEF8E5E1DDFEF9E7228E1EFA27E38E3EFA28241E4F0A38445E5F09F7831E7F09E7B36E9EF9E7E3EEAF09D7C3BEBEF997028ECEF9B7734EEEF997533
EFF0997533F1F0946A23F2EF8D611FF3EF8D6320F5EF926A25F7F08A601EF8EF926D2BF9F0916C29FAEF916E2EFCEF917234FDEF93783FFFEF91743A
00F1C27D2B01F1C37E2B03F1D3913205F1DFA13806F1E2A43A07F1E5A93F08F1D392330AF1DB9B360CF0E0A23B0DF1E8AF460EF0E8AF4610F1EAB753
12F1EBB85613F1E9B34D14F1ECBE5F15F1EBBA5816F1E7AB4018F1DA9A361AF0E5A83F1BF0E7AE461CF1EEC3681EF1EEC3671FF1ECBF6021F1EDC063
22F1EAB75324F0ECBC5C25F1E8AF4627F1F0C97228F0EFC86F29F1E7AC422BF1EAB6512CF1EDC0632EF1EDC2662FF1F0CA7330F1E5A93E32F0EDC165
33F1E9B34D35F1EBBB5B36F1ECBD5F38F1EAB95839F1EAB9573BF1E6AD453CF1EABA593DF1ECC0633EF1EAB85540F1E7B04941F1ECC26743F0E9B653
44F1E6AF4A46F1E8B04947F1EAB24A48F1E9AF444AF1EDBA554BF1F0C3644DF0EBAC3C4FF1EFB95250F1F1BF5C51F1EFB85153F1F4C86A54F0F2BF5A
56F1F2C25F57F1F0BA5358F1EDB0425AF1C679215BF0CF85255DF1D78F285EF1DB932A5FF1D2882661F1DC942A62F1DC952C64F1E6A23265F1DC9934
67F0F3C56468F1E39E2F6AF1EDB7546BF0EEB54C6DF1E9AA3D6EF1ECB8586FF1E9AE4670F1E8AE4772F1E6A53773F0E7A63775F0C1741D76F1E7A83A
77F1E8AC4279F1EDBB587BF1E4A83F7CF1E2A6407DF1E7B04C7EF1E5A83D80F1EBBA5882F0ECBD5D83F1EDC26785F1EABB5D86F0E8B34F88F1E8BE67
88F1E8BE678AF0AC5E158BF1CB85258DF1CA84248EF0C47C2190F1B76D1B92F1C27C2193F0AE631794F1C6812396F1D08E2997F1D89B3498F1CF8F2C
9AF0B8721F9BF1BE7A229DF1B8731F9EF1AE671AA0F1BB7721A1F1B26C1CA3F0C3842AA4F1BC7A22A5F1AD681BA7F1C7892AA8F1B57320AAF0B87721
ABF1B06F1FADF1B37525AEF1C68B2BAFF1C1882EB0F1B27422B2F1BE842AB3F19F5E1AB5F1925115B6F1A2641DB8F19E621DB9F19E641FBBF1985F1E
BCF09A611FBDF1A26B22BFF1AC7928C0F1B07D29C1F1AE7B29C3F1AB7827C4F1B07F2CC6F1A47125C7F1A77427C9F1B28C42CBF1AD7F2ECCF0AC7E2D
CDF1AD8132CEF0A87828D0F0A97B2AD2F1A87B2CD2F0A37326D4F1AA8339D5F0AA833AD7F1A77C2FD9F1986821DAF1A07227DCF1A68039DDF1A98E50
DFF18F5E1DE0F192631FE1F0A17A31E2F1A17931E4F0A38445E5F1A38647E7F19F7C38E9F09F7F3EEAF19E7C3AEBF09E8144EDF1997028EEF19B7835
EFF1906624F1F1906622F2F1946A23F4F18D611FF5F18C611FF6F194702DF8F0865B1DF9F0916C29FBF1926F2EFCF1927030FDF1927133FFF1937A42
00F2C27D2B01F2CC892F03F2E0A13904F3E3A53A06F2E5A94007F2D2903208F2D08D310AF2E0A23B0CF2E8AF460DF2E7AC410EF2E8B14B10F2E9B44E
11F3E8B04812F2E9B14A14F2EBBA5815F3E7AC4116F2E7AD4318F2E3A53A19F2E8AE441BF2EDC1641CF3EDC1641EF2EDBF611FF2ECBC5C21F2EBBB5A
22F2EAB55023F3E6AB4025F2EAB75427F2EFC87028F2E6AC4129F3EBBC5B2BF2EDC1642CF2EDC1652EF2EEC56B2FF2E7AE4631F3E9B34E32F2E9B34D
34F2E8B14A35F2E9B55136F2ECBE6038F2EDC16539F2ECBE603BF2EABA593CF2EEC56C3DF2EBBC5D3FF2E9B55240F3ECC16642F2E9B85643F2E8B44F
44F2DA9B3846F2DEA13A47F2E4A94049F2E0A33C4AF2EAB34C4CF2EBB34B4DF2F0C3644EF2E6AA4350F2DB9A3751F2E8AE4853F2E7A83D54F2F0BE5B
55F2EFB95357F2EFBA5559F2ECB2495AF3F0BF5E5BF2DC962E5DF2CF86255EF2CE832460F2DE982D61F3AB591462F2D9922A64F2D48B2765F2D48B27
66F2E5A23468F2DD962C69F2D7912C6AF2D68E296CF2E7A93F6DF3E8A93C6FF2ECB54E70F2ECB24772F2EAAF4374F2EDB95475F2EAAE4276F2EEBE5E
78F2EBB65079F2EEBF607BF3EAB6527CF2E7A93C7DF2E5A4347FF2E5AB4481F2E8B14B82F2E5A83D83F3DD9D3384F2E7B24D86F2E7B34F88F2E6B250
88F2E6B2508BF2DB9A2F8CF2BF771F8DF3C580248EF2C47D2290F2C6802391F2B76E1C92F2B9711D95F2BD762095F2BD762097F2B66E1D99F2CF8F2A
9AF2D49B3C9BF2BB77229DF2B26B1C9EF2B975209FF2C17E24A1F2C68627A2F2CB8D2BA4F3BC7C27A5F2C88A2AA7F2CE983CA8F2C48627AAF2AC6B1E
ABF2AA681EACF29F5C18AEF2BE8227AFF2C08930B1F3AB6E21B2F2B37724B4F3915117B5F2935217B6F2945418B8F2A46C23B9F3A87225BBF394591C
BCF29B621FBDF2985F1EBFF2A56F24C1F2AE7B28C1F2AE7B28C3F29E6821C5F2AA7729C6F3AC7A2AC7F2AE7F2DC8F2A97728CBF2A97828CCF2B08B42
CDF2AB7D2DCEF2AF863AD0F2AB7D2DD1F2AC8337D3F2A87A29D4F29F6F25D5F2AA8135D7F2A98238D9F2A37627DAF2976721DBF3956420DDF2A6813B
DEF2A68544E0F38E5D1DE1F2956621E3F2A17A31E4F2A38342E5F3A27E3AE7F29E7830E8F29F7C38E9F29E7832EBF29E7B38EDF29E8042EEF2997028
EFF29B7835F1F2997533F3F2946A23F4F28E621FF5F28D621FF7F2946F2DF8F3946F2CF9F28B611FFBF2906A28FCF2926E2CFEF2917030FFF293773C
00F3CB872F02F4DE9F3803F4E2A53A05F4D2903206F3D08E3107F3CF8D3108F3DC9D370AF4E8AF460CF3E7AC410DF4EAB6520EF3EAB65210F3EBB956
11F4ECBE6013F3EBB95714F4E6AB3F16F3DFA03917F4E7AB3F18F4E7AC4119F4EDC0621BF4EDC0621DF4EBB9561EF4EBB95620F4EAB65221F3E9B44F
22F3EBB95824F4ECBC5C25F4EFC86F26F3EFC97028F3EAB85629F4ECBE602BF4EDC0632CF4EDC2662EF4E5A83D2FF4E9B85730F4EAB85632F4EBBA59
33F4EBBB5A35F4EBBD5D36F3EAB75438F3ECBE6039F3EAB9593AF4EBBB5B3CF4EABA5A3EF3E9B6523FF3E8B24C40F4EAB95941F4EAB95843F4D99A37
44F4E3AC4946F4E4A94047F4DD9F3949F3E5AD454AF4E4A83D4BF3EBB9584DF3D796354FF4E8AF4850F4EEC16251F4E3A43B53F4EFC16254F4E8AA3E
55F3DC993557F4DB993658F3ECBA5A5AF4D390325BF4E3A5405DF4CA80245EF4B5661A5FF3C1751F61F4A9581462F3BB6D1C64F3CA7F2265F4C67B21
66F4C0741E68F3E3A0346AF3E5A3346BF4EEBC596CF4E7A93E6EF3DD9B346FF4EBB14771F4EBB24A72F4EEBE5E73F4ECB65175F3E7A63576F4E5A73B
78F3ECB85579F4ECBD5D7AF4EEC56A7CF3ECBC5C7DF3E9B24C7FF4EABA5980F3EABA5982F3E7B35283F3DD9D3384F4EBC06686F3E2A43888F3E4AB44
89F4CC88298AF3D6932B8CF4E2AD4A8DF4B46A1B8EF4B9701D90F4AB601792F3B8701D93F3C47F2394F3B9721E95F4C17C2297F4D2922C98F3BA741F
9AF3BE7B239BF4CB8A289DF4BF7D239EF4C28125A0F3AA641AA1F4B77420A3F4B87621A3F4B87621A6F4B57421A7F4B27120A8F3B47321AAF4B27221
ABF4AA6B21ADF4BC8128AEF4B27523AFF3B17322B1F4AC7123B2F49C5E1CB3F3B07725B5F48F5219B6F4A06721B8F4A87025B9F4A26A22BBF49D6420
BCF493581BBDF3965D1DBFF4A57024C1F3AD7A28C1F4AC7928C3F4AE7C29C4F49F6922C6F4AD7B29C8F4A77426C9F3AF7F2DCAF4B2893BCCF4A57326
CDF4AD7F2FCFF4AD8233D0F3AA7B29D2F4AB7E2ED3F3AA7D2ED4F4A87A2AD6F4A77B2DD8F4AA8339D9F4A77B2DDAF4A67B2DDCF4966622DDF3A98946
DEF4A57B30E0F4A27C35E1F489561BE2F3986A24E4F4A48340E6F4A17D37E7F3A1813FE8F4A17E3BEAF39D7731EBF49D7731ECF49F7F3EEEF39E7F40
F0F4997129F1F49B7835F2F3997533F4F3946A23F5F4946A23F6F38D621FF8F3946F2CFAF38B611FFBF48B611FFCF3906B28FDF4916B29FFF3916E2C
00F5DD9E3802F5E3A53B03F5E3A53A05F5CE8C3006F5DA9A3607F5E0A33C08F5EBBA590AF5E7AC410BF5E8B14A0DF5EAB6510EF5EBB95710F5ECBF60
11F5EBB85513F5E6AA3E14F5E3A63C15F5D8983517F5E8AE4418F5EDC1641AF5ECBE5F1BF5EDC2651CF5EBBB5A1EF5ECBE5F1FF5EAB75421F5EAB754
22F5E9B34D23F5EBB95725F5EBBA5826F5E7AE4528F5EAB55129F5EDC0622BF5EDC1642CF5EFC86F2DF5E6AD452FF5EBB95731F5E9B55132F5E8B14A
33F5E9B55035F5EAB85536F5ECBE5F37F5ECBF6239F5EABA5C3BF5EBBD5F3CF5E9B4503DF5E9B7553FF5ECC16540F5E9B65342F5E6AE4943F5D39335
44F5E6AE4746F5E5AC4447F5DFA23A49F5E2A53B4AF5E5AC434BF5E3A9444DF5E7B4524EF5E6B04B50F5EAB75351F5EEC16353F5EBB95754F5D99836
56F5ECBA5857F5EBB44B58F5EEBC5A5AF5E5A83F5BF5DC9A335DF5C67C235EF5CB812560F5D48D2A60F5D48D2A62F5C87E2363F5D28A2866F5E3A135
67F5CC842668F5E6AA4169F5E6A5386BF5E7AC456CF5ECB7536DF5E4A53A6FF5E2A23871F5EBB95772F5EAB24A74F5E9B04675F5EDBF6076F5E8AE44
78F5EEC56A79F5EEC4697BF5E9B4507CF5E5AA407EF5E5AC457FF5E9B95980F5EDC66F81F5E9BD6483F5E4B15285F5E6B35186F5E7B75988F5E2AD4B
88F5E2AD4B8BF5E7BE668BF5E7BE668DF5C782258EF5D39B4290F5B46C1C91F5B2691B93F5B26A1B94F5BB762096F5B56F1E97F5BC772198F5B8721F
9AF5B976229BF5B36E1D9CF5AD671B9EF5AA641AA0F5A45E18A1F5BB7923A2F5BC7C24A4F5B37120A6F5BC7D25A6F5BC7D25A8F5BC7F26AAF5C8973F
ABF5BD8228ACF5B87D26AEF5AE7223AFF5B17625B0F5AB7023B2F5A97024B4F5A76E24B5F5995E1DB6F5975C1DB8F5A87125B9F5985E1DBAF5A97225
BCF5945A1CBDF5975E1DBFF5A06822C1F5A46E24C2F5AC7828C3F5B07D29C4F5AA7627C6F5AC7928C8F5AF7F2DC9F5AD7C2ACAF5AA7929CCF5AA7A2B
CDF5AA7928CEF5B08B41D0F5AE8538D2F5AB7D2DD3F5AB8133D5F5A97C2DD6F59F6E24D7F5AA8339D9F5AB863FDAF5A77B2CDBF5A27427DDF59E6F25
DEF5A8853FE0F5AA8F52E1F59E732AE3F58F5E1EE4F5986B25E5F5A68A4CE6F5A2803BE8F59F752CE9F59F7932EBF5A18242EDF59F7F3FEEF59E7D3B
EFF59E7F3FF1F599712AF2F59B7835F3F5906623F5F5906622F7F58D621FF8F58D621FF9F5895E1EFAF5946E2AFCF58A601FFDF584581CFFF5926F2D
00F7E3A53B01F6E3A53B03F7CD8A3004F6CE8B3006F7EBBB5A07F7E8AF4609F7E8B14A0AF7EAB5510CF6EAB6520DF7E8B0480EF6E8B0470FF6ECBE60
11F6EAB75312F6E6AA3E14F7E2A43B16F6E8AF4717F7EEC46A18F7EBBA581AF7ECBC5C1BF6EBBB591DF7EAB7541EF7EAB7531FF7EAB85521F7EAB550
22F6EBBA5924F6EFC76E25F6E4A83F26F7EBBB5B28F7EDC16429F6EDC1642AF7EDC0632CF6E8B14A2DF7EBBC5E2FF6E9B34E30F6E9B55131F6E9B551
33F7EBBD5E35F7EBBD5E36F7ECBD5F38F7EBBB5A39F6EAB9573BF7E8B34D3CF7E9B7543DF6E9B4503FF7E9B65340F7E9B65442F7D5963743F6E4AE4B
44F6DEA03A46F7DEA03947F6E5AC4449F6E4A73C4AF7E5AF4C4CF7E7B24E4DF7E8B7564EF7E5AD4550F6DDA03B51F6E6AE4753F6EBBA5854F7EABA5A
55F6E5AA4157F7E1A13558F6ECBB5A5AF7E7AD465BF7EAB44D5DF6ECB8525EF7EDBC5B5FF6EFC66D61F7DE9C3462F6D7922C64F6EAB04566F6E8A93B
66F6E8A93B68F6EEBF5F6AF7EEC1636BF6EDBE5D6CF7E8AE446DF7F0C76E6FF6E8AC4170F6E5A53772F6DD9B3273F6E7AE4574F7EAB85676F6EDC265
77F6F1CE7A79F7E3A63B7AF6E8B4507CF6E5AB437EF6E2A73F7FF6E8B65480F6E8B85882F6E3A83F83F6E4AC4585F6E3AC4686F6DFA33987F6E3B04E
89F6E8C26D8AF6D596318BF7E0AD4C8DF6BF78218FF6B56D1D90F7C7862B91F6B7701E92F7AF671B95F6B26B1C96F6BC782197F6CD8D2C99F7B77420
9AF7AF6A1D9BF7B977229DF6BF7D249EF6A76119A0F7C28327A1F6B57422A2F6C58728A4F7B97A25A5F7BC7F27A6F7AD6D20A8F7BB8029A9F6C89233
ABF7B37B2BADF7B37A28AEF6B77F29AFF6B7802BB1F6A46A22B2F6AC7326B4F7AC7426B5F6A66E24B6F68F5219B8F69F6621B9F6A77024BAF6A36B22
BCF69D6520BEF69B621FBFF7975E1EC0F6A26B22C2F7A26C23C3F7AD7928C4F7AF7C29C6F79E6821C8F6B18434C9F7B18638CAF7AD7C29CCF7B2893D
CEF7A47225CEF6A57427D0F7B18C43D2F6AA7B2AD3F7A67627D4F7AB7D2CD6F6A57627D7F79F6E24D8F7A87B2CDAF7A98137DCF7A67A2DDCF6A47627
DEF69F7126E0F7A7843FE1F7A6813AE3F7906020E4F78D5C1DE6F6A27C35E7F7A17A31E8F6A17E39E9F7A17C37EBF79E762EEDF69E7A35EEF79E7B38
F0F69E8040F1F69C7936F2F699712AF4F6906623F5F7906624F6F6906622F8F68D621FFAF6895E1EFAF78D621FFCF7936C28FEF7895F1EFFF784581C
00F8DB9C3701F8D3913303F8D5943404F8E2A53D05F8EBBB5B07F8E7AC4108F8E8B14A0AF8EAB7530BF8EBBB5A0DF8ECBD5E0EF8EAB75410F7EAB754
11F8E5AB4113F8E5A83D14F8E7AD4415F8EAB75417F8ECBC5C18F7EBBA581AF8EBBB5A1BF8ECBC5B1DF8E9B44F1EF8EBBA5920F8E8AF4720F8E8AF47
22F8EFC87024F8EAB55125F8EBBA5926F8ECBD5E28F8EDC06329F8EDC2662BF8E6AB422CF8E8AF462DF8EBBC5B2FF8E9B55130F8E8B24B32F8ECBE5F
33F8EAB75335F8ECBF6236F8E9B85838F8ECBE6039F8ECC0643AF8E9B7553CF8E8B34E3DF8ECBF623EF8E8B34E40F7E9B65441F8D8993743F8DEA039
44F8E4A94146F8E4AB4347F8DEA13A48F8E3A73C4AF8D899384CF8EABF634DF8E6AF494FF8E2A63D50F8E4AB4351F8E5AD4753F8E1A43B54F8DEA139
56F8E6B14C57F8E6AE4658F8E5AC445AF8E8B24D5BF8EAB9575DF8E1A43E5EF8E5A93E5FF8EBBA5961F8E6AE4762F8E3A43864F8E6A83A65F8E9B048
67F7E8AC4168F8E8B4526AF8EBBA576BF8E9B14A6CF7E8AE446DF8EDC2666FF8EAB75471F8E2A43B72F8EBBB5A73F8E9B55175F8E6AC4377F8E3A83F
78F8E2A63D79F8E9BA5C7BF8E7B4527CF8E3A9417EF8E3A83F7EF8E3A83F80F8E3A94181F8E3AB4583F7E1A84085F8CB882B86F8E1AA4587F8DFA641
89F8CC8C2F8AF8DFA8458CF8D9A3458DF8DBA33F8EF8E0AF5190F8DDA94791F8CD8D2B93F8CA882894F8C2802596F8D0963797F7C8872898F8C68628
9AF8C788299CF8C587299CF8C587299EF8C08127A0F8B47322A1F8AE6C1FA2F8BC7F27A4F8B87A25A5F8BC8028A7F8BF872FA8F8BB832DAAF8C49034
ABF8B67E2AACF8B27A28AEF8B7802BAFF8B67F2AB0F8BC872DB2F8A86E24B4F8AA7225B5F8A86F24B7F8905319B7F8905319BAF8A66F24BBF8A36B23
BCF8A66F24BEF892571BBFF89B621FC0F79E6621C1F8A06A22C3F8AE7A28C4F8B07D29C6F8A57024C8F8AE7D2AC9F8AA792ACAF8AE7E2CCBF8AA7827
CDF8B2893BCEF8A9792BD0F8B08A41D1F8AD802FD3F8AA7C2DD5F8AB7E2ED6F8AA7D2DD7F8A87B2CD9F8A87C2EDAF8AC8841DBF7A98136DDF8A77C2F
DFF8956320E0F8A57C31E1F8A98A49E3F8A58340E4F88F5F1FE5F88E5D1DE7F8A48240E8F7A27E39EAF8A07931EBF8A28240ECF7A07E3AEEF8A18445
EFF89F7D3AF1F89E7E3DF2F89F8244F3F89B7733F5F89A7836F7F8997532F8F8906622F9F8946A23FBF88E6320FCF8895E1EFEF894702DFFF784581C
00F9D3913301F9CD8B3003FAECBC5C04F9EBBC5B06F9E7AC4107F9E8B14A09FAECBC5B0AFAE9B34C0CF9ECBC5D0DF9EAB8540EF9EBB95610F9E5A93F
11F9D5943413F9E7AE4514F9EAB54F15F9EEC46816F9EDC06318FAEBB9561AF9EAB8551BF9EEC3671CF9E9B54F1EF9E9B14A1FF9E8B14921F9EFC86F
22F9E9B44F24F9ECBE6025F9EAB55127F9EDC06328FAEDC16529F9EEC4692BFAECBF622DFAE9B34D2DFAE9B34D2FFAEAB95730FAEBBA5932F9EBBB5B
33FAEDC16535FAE9B44F36F9E1A54138F9ECC06239FAE9B6533BF9E9B5513CF9E9B5513DF9ECC0643FF9E8B45040FAD7973642F9E6AE4743F9DD9E38
45F9DC9E3846F9E5AE4748F9E5AC4348F9E5AC434AF9DEA1394CF9E9BB5D4DF9E4AA414EF9E6B24D50FAE4AC4451FAE4AD4653F9E1A53B54FAE0A43A
55F9E0A53E57FAE5B14D58FAEAC36C5AF9DA9D395BF9E6AF495DFAE3AA445EF9E5A83C5FF9E5A93E61F9CB852A62FAE4A93F63F9DD9C3466F9E9BA5D
66FAE5AB4168F9E7B04869FADFA1386AF9E4A73B6CF9E3A53A6EFACA842770F9E5AB4470F9E5AB4472F9E3A63B73FAE3A94075F9E9B95976FAE7B451
78F9E7B35079F9E4AB437BFAE5B3517CF9E5B24F7DF9E4AD477FF9E9BE6580F9EBC77382FADFA64183FAE4B75B84F9DB9D3586F9DEA53E87F9D89B35
89F9DEA8458AF9DFAC4C8CF9D8A54B8DF9DFAF508EF9E1B45A90FAD9A44491F9CB8B2C93F9C9892995F9CE8F2C95F9CE8F2C97F9D2963199FAD19938
9AF9D39F429BFAD4A2459CF9C1842A9EF9CC9639A0F9D09C3FA1F9D1A44CA3F9C99233A4F9CA9A41A5F9C59036A6F9CCA350A8F9CBA555A9F9C59439
ABFAC39034ACF9B67E2AAEFAB8802BAFFAB8822BB0F9BE892FB2FA9F6320B3F9AC7326B5F9AA7225B7F994581BB7F994581BB9FAA36B22BBF9985E1D
BCF9A97225BDF9A16922BFFA91561AC0FA9B631FC2F9AB7727C3F9A46E24C4F9AE7B28C6FAB07D29C8FAA77326C9F9AD7C29CBF9A57225CCF9A77427
CDF9B08435CFF9AA7928D0F9A57427D2F9AC7D2CD3F9B39450D4F9A97A29D5F9AA7B2AD7F9AA7C2BD9F99D6C23DAFAA37427DBF9AB863EDDF9A6792A
DFFAA27426E0F9976722E1FA9E6F25E2F9A57D34E4F9A37F3AE6F98B591CE7F9956621E8F9A3803CEAFAA37F3BEBF9A07930ECF9A38444EEF9A07E3B
EFFAA07E3AF1FA9F7D3AF2FAA08142F4F99B7631F5FA9B7631F6F99A7836F8FA916624FAF9946A23FAF9946A23FCF98E6320FDFA8E6320FFFA926923
00FBD3923301FBE4A73D03FBE8AF4605FAE7AC4106FAE8B14A07FAE9B44E09FBE9B34D0AFBEBBB5A0CFAEAB8550DFBE6A93F0EFAE6AA3F0FFBD79736
11FBE8AE4513FBEDC06214FBEEC46916FBEDC06217FBEBBA5819FBECBD5D19FBECBD5D1BFBECBD5E1CFBE9B34D1EFBEBB9581FFAEBBA5821FBE9B24B
22FBEBBA5924FBEDC16425FAECBE6026FBEDBF6128FBEDC16529FBE5A83D2BFBEBBB5B2CFBE8B24C2EFBE8B24C2FFBE9B55131FBEAB65332FAEBBB5A
33FBEBBC5C35FBE7AF4836FAEABB5D38FBEAB95739FAE9B6533BFBE8B4503CFAECC2673DFBE9B6533FFBE4AA4240FBD99B3842FBDD9E3843FBE5AC44
44FADFA23A45FBE6AE4848FBE6B14D49FBDA9C374AFBE5AC444BFBEABE624DFBE7B4514EFAE4AC4550FBE4AA4251FBE4AA4153FAE1A73E54FBE1A43A
55FBE9BD6157FBE7B95B59FAE6B4545AFAE8BB5F5BFBEAC36C5DFBE9C26C5EFBEAC46F60FAE6AF4861FAE5AE4862FBE5AF4B63FBE7B65565FBDEA33E
67FBE7B65468FBE8B7576AFBE3A83E6BFAE1A53D6CFBE7B8596DFBE1A7416FFBE4AC4570FBE6B65772FBDEA33F74FBE2A63D75FBE4AF4A76FAE7B451
78FBD8983179FBCF8D2C7BFAE5B3517CFBE5B4547DFAE7BA5D7FFAE7BC6180FBDFA33A82FBDCA23E83FBD2943384FBDDA64186FBDEA84488FAE0B053
88FAE0B0538AFBDEAD4E8BFBD9A2408DFADAA23F8FFBD9A4438FFBD9A44392FBCE933392FBCE933394FBB9772595FBBF812B97FBD8AC5698FBCB9843
9AFAD39D3C9BFAD4A2459CFACE94329EFBCC993D9FFBC79135A1FAD1A752A2FBCA993FA4FBCB9F4AA5FBC99B44A6FBC89A44A8FBC89C46A9FBC99F4C
ABFBC49034ACFBBB842DAEFAB8802BAFFBB8812BB1FBBB852DB2FBA36922B4FBAC7426B5FBA86F24B6FBAA7125B8FA92551AB9FB9F6520BBFBAB7426
BCFB985D1DBEFBA16822BFFA91561AC1FB985E1EC2FB9C6420C3FBAC7727C5FBAD7A28C6FBAD7A28C8FBA16C23C9FAAC7928CBFAAF7F2DCCFBAA792A
CDFAA87628CFFBB38C41D0FBA9792AD1FBAA7928D3FBAD8131D5FBAC7F2FD6FBA57526D7FBAB7E2ED8FBA97B2BDAFAA37427DBFAAA8034DDFAA98137
DEFBA98136E0FBA47627E1FB966520E3FBA7833CE4FBA57E35E5FAA27B34E7FA8B591CE8FB8E5D1DEAFBA4823FEBFBA38240EDFBA07A34EEFBA38545
EFFB9F7831F0FBA07D3AF2FAA08142F4FB9D7B39F5FA9B7631F7FB997029F8FB9A7836F9FB916724FBFB906622FCFA8D621FFDFB8D621FFFFB8A5F1E
00FCE4A83E02FCE8AF4603FCE7AC4105FCE9B34D06FCEAB75307FCECBC5C09FCEBBA580AFCEBB8550BFCEBBA580CFCE6A93F0FFDE7AC4110FCE7AD43
11FCE7AB4012FCEDBF6114FCECBE5F16FCEBBB5B17FCEBB95718FCECBE5F1AFCEBBA581CFCE5A93F1DFDEDBF611EFCEEC46A1FFCEFC97121FCEAB652
22FCEBBA5924FCEDC06325FDEBBC5C27FCEFC87028FCE7AE4429FCE0A33D2BFCE9B34E2CFCEAB6522DFCE9B5512FFCEDC16530FCEBBC5D32FDECBF62
34FCE5AB4235FCEBBB5B36FCEDC56B38FCE9B45039FDE9B5523AFCE8B24C3CFCE8B4503DFCE9B8573EFDE3A84040FCE7B24F42FCE4A94043FCE0A33B
45FCE1A43C46FCE3A63C47FCE6B04A49FCE3A9414AFCE8B8574BFDE5AE474DFCE4AD474FFCE5AD4650FCE4AC4551FCE3AA4153FCDC9E3754FCE1A740
56FCE5B25057FCE9BF6658FCE7B95C5AFCE7B85A5CFCE7BA5D5DFCE9C26A5EFCE7BC6260FCE4B35461FCE2AF4E63FCE5B65964FCE3AF4D65FCDFA845
67FCE4AF4C68FCEBC67169FCE7B95C6BFCE6B6566CFCE2A73F6EFCDA9B346FFCD89A3670FCE0A53C72FCE5B35374FCE4B14F75FCE2AD4A76FCDEAC52
78FDCF8E2D79FCD899347AFCCF8C2B7BFCDEA8467DFCE2B2547FFCE1AD4C80FDD89C3681FCE0AC4983FCE0AD4D85FCE1B55986FCE2B65D87FCDFB052
88FCDDA8468AFCDAA23D8CFCDCAB4C8DFCDFB7608EFCDCB15890FCD6A14291FCDAAC5193FCD59E3C94FCD7AA5096FCD5A34697FCD4A24498FCD09A3A
9AFCCD993C9BFCB67C2D9DFCC58D309EFCC38B30A0FCB17527A1FCBB822BA2FCCB9D44A3FCCB9E47A5FCCDA758A7FCCAA04DA8FCC99D47AAFCC59339
ABFCC49035ACFCC18B30ADFCB67F2AAFFCB57E2AB1FCBB862DB3FC995C1DB3FC995C1DB5FCA97024B6FCAB7325B8FCA16721B9FC94581BBBFDA06621
BCFCA46B23BEFCA67024BEFCA67024C0FC91551AC1FC9B621FC3FD9A611FC5FCA87325C6FCAC7827C8FCAB7727C9FDA36F24CAFCAD7A29CCFCB38B3F
CDFCA87526CEFCA77526D0FCB38F47D1FDAF8232D3FCB28E46D4FCAB7D2CD6FCA87829D7FCAB7E2DD9FCAA7C2BDAFCA87B2CDCFCA87C2FDDFCAC8841
DEFDAB873FE0FCA67B2DE1FCA17325E2FC976621E4FCA7813AE6FCAA9053E7FC926322E8FC88561AE9FC8E5E1EEBFCA68A4CECFCA48442EEFCA07A34
EFFCA28241F1FD9E7831F3FC9E7B37F4FCA08243F5FC9D7B38F7FC9B752FF8FC997028FAFC916724FBFC997532FCFC906622FDFC946A22FFFC8E6320
00FEE8AF4601FDE8AF4603FEE9B24B04FDE9B24C05FEECBD5D07FDE9B44F09FDEBB8550AFEE6AA3F0BFEE7AE450CFEDE9F380EFDE0A23910FEEDBF60
11FEEEC36813FDECBC5C14FDEEC56A16FDEBB85517FEECBE5F18FDEBB9561AFEE8B0491BFEE8B14A1CFDE8AF471EFEEDBF611FFDE8B14920FEEFC66D
23FDEDC16424FEEBBC5C25FDEBBC5C26FDEDC16428FEE9B55329FEEBBB5A2AFEE8B24C2CFEE9B34D2EFEECBD5E2FFDECBF6130FEE9B65332FDECBF62
33FEE1A54135FEEDC46A36FDECC06338FDE9B55039FDE9B5523AFDE9B6523CFDE9B7553DFDE7B14B3FFEE7B35040FDE6AE4742FDE5AC4343FEE3A940
44FEE3A73E46FEE6AE4647FEE2A84249FEE7B24E4AFEE8B8584BFEE4AB434DFEE0A33B4FFDE5AD464FFEE4A94051FEE2A63C53FEE1A53A54FDE6B554
55FDE6B55457FEE9BE6458FEE5B14F5AFEE9BF665BFEE4B24F5CFEE9C36C5EFDE7BD635FFEE5B65861FDE4B45562FDE5B75A64FDE2AF4C65FDE2AE4C
67FEDDA23B68FEDCA03969FEDFA7416BFDDEA5406CFDCD8E346EFDE1AA466FFDDBA24071FDD89A3672FDE0A94573FEDAA14075FED9A24377FEE2B458
78FED79D3A79FDC784297BFEE0AF517CFEDDA53F7EFED9A03D7FFEDCA84981FDDCA54382FEDFB35883FEDEAD4F84FDE0B35786FDDBA54188FDDCAA4B
89FED7A2428AFDDFB8628CFEC98E328DFDDBAF568FFDD59F3E90FDD49F3E91FDC88D3292FDCA8F3194FDBD7F2995FDAD6C2297FDCCA05098FEC48A2F
9AFEC48B2F9CFEB77B299DFDC68E309EFDC0872EA0FEB47828A1FEAE7225A2FEC28B31A4FECCA14CA5FECCA451A6FDC28C32A8FEC99B44AAFEC9A04D
ABFEC49033ADFEBF892FADFEBF892FAFFEBA832CB1FDB67F2AB2FEBE892FB3FEAE7627B5FEAB7326B6FDA87024B8FDA97125B9FD905319BAFDA16721
BCFEA06721BEFEA46C23BFFEA77024C0FD965C1DC2FD985F1EC3FD9A611FC4FEA26B23C6FEA36D23C7FDAE7B29C9FDA36F24CAFE9D6721CCFEAE7C29
CDFDAE7E2CCFFEA97727D0FEAF7F2DD1FEB48F45D3FDAD8030D4FEB08A40D6FEAD8233D7FEAD8233D9FDAC8133DAFDAA7E2FDBFDA87A2ADDFEA57628
DEFEAA8034E0FEA98137E1FDA67B2DE3FE9B6B23E4FDA57C32E5FEA67E35E7FEA57F37E8FEA58340EAFD8E5E1DEBFE91611FECFDA3803BEEFEA27D37
EFFD9F782FF0FE9F752BF2FE9F7932F4FE9E7933F5FDA08243F7FE9D7C39F8FD9B752FF9FE9B752FFBFE9A7736FCFD997532FEFE906622FFFE946A22
00FFE7AC4101FFE8B14A03FFEAB75304FFECBD5E05FFEAB65208FFEBBA5809FFE7AB400AFFE7AD430BFFE0A1390DFFE4A63C0EFFE8AF4610FFEEC46A
11FFEBBB5912FFEEC36814FFECBD5D15FFEAB85517FFEAB65118FFE9B44E1AFFE9B24C1BFFEBBA581DFFEFC76F1EFFE8AE4520FFEBBB5A21FFEDC164
22FFEDC06323FFEDC06325FFF0CD7827FFE5A94028FFEBB95729FFE9B34E2BFFE9B5512CFFEAB9572EFFEBBD5D2FFFEBBA5931FFECBE5F32FFE8B24C
34FFECC06334FFECC06336FFE9B75437FFE9B45039FFEAB9583AFFEABA593CFFE7B04A3DFFE2A63E3EFFDB9D3940FFDC9E3841FFE5AC4343FFE6AE47
45FFE4A83E46FFE6B04A47FFD7983748FFE3A73D4AFFE6AF494CFFE4AB454DFFE4AA434EFFE5AD4650FFE3AA4251FFE2A73E53FFE3A94154FFE9BE63
55FFE5B24F57FFE8BB5E59FFE7B85B5AFFE9BF665BFFE6B6575DFFE9C16A5EFFE7BC625FFFE5B75961FFE6BC6163FFE2AD4963FFE2AD4965FFE2AD4B
67FFDDA23B68FFDBA03A69FFDFA7416BFFD497346CFFD295336EFFDBA23E6FFFC98A2F71FFD6993572FFD99F3A74FFC3832D75FFD69C3A77FFD39734
78FFD9A24079FFDAA33E7AFFDFB1567CFFDAA23D7DFFD59B397FFFDCAC4E80FFDAA84982FFDCB05883FFDAAB4F85FFBF822E86FFAF6D2388FFB77A2D
89FFAF6E248AFFBC7E2A8BFFAA67228DFFC4882E8EFFBF822C90FFAA692291FFA7652193FFB1722694FFC68C3095FFC48A2F97FFD5B16098FFC99235
9AFFC1872E9BFFB77B299DFFBF852D9EFFC28A2FA0FFB97F2AA1FFAA6D23A3FFCCA04AA4FFCDA34FA5FFCA9D46A6FFCBA24EA8FFCAA04CA9FFC99D47
ABFFC59338ACFFC49034AEFFB67E2AAFFFB37B29B1FFB8822BB2FFB7802BB4FFA06520B5FFA97024B6FFA97125B8FFA87024B9FFA76F24BAFF905219
BCFF9F6520BDFFAB7526BFFFA97326C0FFA06821C2FF955B1CC3FF9A611FC5FFA67025C6FFA46E24C7FFAE7A28C9FFAE7B29CAFFA77225CCFFAC7928
CDFFA97729CFFFAD7C2AD0FFA87627D2FFB38E45D3FFAA7928D4FFA57427D6FFAB7C2CD7FFB18D45D8FFA77829DAFFAB7E2FDCFFA97B2BDDFFA27326
DFFFA97F33DFFFA97F33E1FFA98137E2FFA77C2FE4FF996822E6FFA88642E7FFA47A2DE8FFA6833DE9FFA37D37EBFF8C5B1CECFF946520EEFFA17A32
EFFFA27F3AF1FF9F772EF2FF9F7932F4FFA07E3CF5FF9E7832F6FF9E7A35F8FF9E7D3CF9FF9F8347FAFF9B752FFCFF9A7735FEFF997532FFFF906622
}
\drawBodyMesh{\redMesh}{%
00006D2D28020076312B030075322C040062292505005E262207005B2421080054211E0A0051201D0C006328240D0076312B0E006229251000692C27
11006E2D2813007E342E140055221F150050211E17005C262219004C201C19004C201C1B006128241C0051221E1E0061282420006C2F2921005A2722
22006A352C230051272125004A211C260052231F280050221E2A005728222B0064332A2C005A2F262D005C31272F00542A2331005C322831005C3228
3300593027350064332A36005B2F2738004C272039005E30283A004A261F3C00552A233D00562B233F0042211B400050231E41004E201D4300411B18
450050211D460051211E47004F201D49005626214A005727224B005127214D0051231E4F0050251F50005A2D255100542A235200572D2554004B221D
55004D201D570051241F58004D1F1C5A004219175B00421A185D005324205E005325205F0055252061004E221D62005826216400592E2565004D261F
670055272268005329226A004B221D6B004D211D6C005424206E005C31286F00553227700059362A72005B362A7300613C2E75005E3C2D7600623F30
78005732277900502C237A005730277C00512D247D004D26207F00562D2581004F2A22820050282183004F251F85004F221E8600421B1887004A1D1B
89004A1D1A8B00471D1A8B00471D1A8D00441A188F003814138F00381413910030111093003714139400431917960053221E97005D29239800532520
9A004F211D9B0050211D9C004D1F1C9E004B1F1B9F0054231FA100542621A30052211EA4004F211DA60051251FA60051251FA800542621AA00522621
AB00532922AD00522721AE00512520AF00542520B1004A1F1BB2004A1E1BB4004C1F1CB50055231FB700552A23B800552922B900572923BA00532721
BC00522420BE00562721BF00552621C000552620C200562922C300562822C400542621C600491E1BC800572A23C900552A23CA00532A23CC00562A23
CD00552922CF0051221ED00052231FD100532420D300532520D400552922D600572E25D700562F26D800583428DA00583529DB00573127DD00573328
DE00572F26E000542B23E100542621E20052231FE40053221FE500542420E600532520E8004F211DEA004D1F1CEB004B1E1BEC004B1E1BED00461C19
EF00461C19F100401917F2003A1614F3003E1716F5003A1614F600381513F800341312F9003B1615FA003C1715FC003A1614FE00411917FF00411917
00017B342E02026D2D28030176312C040174312C050161292407015B242108025B24210A0255211F0C024D1E1C0D01682A260E016E2E290F02692C27
11026F2E291202682B26140178312C15026A2B2716014A1E1B190253231F190253231F1B016629251D015824211E025D26221F01662A2621026D2D28
22025A2722230267322A250154262127014C201D28014A211C29024F221E2B015C2D262C015F31282D025B2F262F0249251E3101572C243202582E25
3402572F26350154292236025E2F2738014E2C2339024B271F3B01542C243C015A2F263D015429223E02552B23400242211B410250231E43014D201C
450153221F4601491E1B4701461D1A49025926224A015929234C015027204D015425204E025424205001562A235101562A235302542A2354014D241F
55024C221D57015525205902451B195A014319185B014019175D0251231E5E0253241F600253241F61014E221E62015725206301572A2365014A241E
670251272168015429226A014D241E6B014C211D6C02481D1A6D0157252170014A221D700252241F72014E241E740151241F750150251F76014B201C
780152262079014E231E7A015727217C025732277D02522F257F02522B2380024E272081025227218302532B2385014E221E8602522E248702512C23
88024F2A228A015525208C0150211D8D0249241E8E014B1E1B90013413129101331211930137141394024018169601582420970252241F990250231E
990250231E9B014D201C9D014F201D9F01562520A001542721A10254241FA3014F201DA401552520A501552721A702552621A8015A2923AA02532822
AB01542B23AC01502721AE02532520AF02522420B1024B1E1BB2014C1F1CB3014D1F1CB502582722B602552A23B801572B24B902542721BB0252241F
BC0250231EBD01552621BE0152241FC001532620C101532621C401532620C50150221EC6014E201DC801542922C902542B23CA01532B23CC02512721
CD0252231FCE0251221ED00152241FD10250211ED301542721D402552A23D601552E25D701583429D901593429DA01563127DB02573328DC02573228
DE02562F25E001542721E10252231FE30152221EE40153231FE60152221EE7024D1F1CE8024E201DE9014D201CEB02471C1AEC01461C19EE01461C19
F0023C1615F1023C1715F2013D1715F402391514F502361313F7023A1614F8023C1715F9013C1715FA013B1615FC013C1715FD01411917FF02391514
0003682A26010374312C03036D2D280403632925060373312B08025B242109035B23210A035923200C0354211E0D034C1E1B0E03461C1A0F0377302B
11036A2C2713036B2C2814026E2D2815036F2E29170356221F190353231F1A034E211D1B03491F1B1D036E2D281E03471E1B1F0353221F21026D2D28
22036D2E2924036E372D250248221D2603512520280354241F2A034D211D2B03662E272C035728222E035A2F262F035B302731024E26203203562A23
3403562E253503592F263603572B24370361312839034C2B223A035C2E263C03532C233D035A2F263F03582E25400242211B41034B221D4303592421
4503451C19460352211E47034A1F1B480253221E4A0353241F4B035727224D035227214F035B2A2450034F251F5103572B245203542A235403552922
55034B221D570355231F580351241F5A024319185B034119175C03431A185E0253241F6003552520610352221E620254231F6303522520650350211E
66034B1F1B680253262169033814136B034E1F1C6C034B1E1B6D0353241F6F03522721710358302672034F292174034F2A2275035933287603522A22
78035129227903532B237B03552D247C025732277E034C261F7F03512A22810353262182035526208302532B23840351262085034F282187034D211D
880349201C8B034E221E8B034E221E8D034F221E8E034D201C900352262092034D241F92034D241F940350211E9503491D1A97034E211D9803582420
9A035425209B02491E1B9C034F211D9E0351211E9F03562822A10351231EA3034E201DA403552621A50350251FA6034E231EA803512620A903522621
AB03532922AD03522620AE03542520AF02522420B0034B1F1BB2034C1F1CB403572420B502582722B703592B24B803572822B903552923BB0352241F
BC03552621BD0352241FBF03532620C003532621C203542621C303532620C4034F211DC603582923C703552922C903552C24CA03552A23CC02512721
CD0350211ECF02532420D0034C1F1CD103532520D303552922D403562E25D503573026D703573328D803583428DA03563127DB03573328DD03573026
DE03532822E00352231FE10352231FE303542721E40353231FE50351221EE7034D1F1CE8034C1F1CEA03481D1AEB03461C19EC03471C1AEE03431A18
F0023C1615F103411917F2033A1614F403361313F503341312F7033C1715F8033B1615FA033D1715FB023C1715FC02411917FE03391514FF03381413
000479312C0104692B2703047A332E04046D2D28060478322C070472312B08046028240A045B23210C0455211F0D0554211F0E044A1D1B100478312C
1104662B2612046E2E2914056C2D281505692C2716056A2C27180456231F19044D201D1B055925211D054B201C1E046D2C281F044E211D21045F2723
22046329242405632B2525055F2B252704562722280450241F29044E211D2B045826212C04642E272D045C2D262F055B2F26300563342A3205512922
3304562C2434055B31273704592C243804522A2339045F342A3A044C28203C044B27203D045B31273F055529224004552D2442054A221D43044E211D
45043F1A174605461D1A47044E201D48044D1F1C4A045625214C045425204D045529224E0454252050045529225104582A235304562C245404542A23
55044D241F570450211D58045525205A04441A185B044319185D0452231F5E0452241F6004481C1A6104491D1A620438141364052D0E0F6504321211
670430101068052B0D0E6A053310116B043914136C044119176E055528226F04552F257104532F2572044F2C2373044D2E2475044E2F2476044B2921
78054F2A227904542E257B044D27207C055325207D04502B227F044B201C80044F221E8204461A1883054A1C1A8404441A1886043D17168804391514
88043915148A043C16158C04451A188D04471C198E044D221E9005461C199105481C1A93044A1E1B94044D201C96044C1E1B970453221F990550201D
9A045A2A239B045128219D0450221E9E045628229F05582E25A1044D201DA2044F201DA404592923A604532620A7045A2923A804532721AA04542A23
AB05532822AC044E231EAD04532621AF044D201CB1044A1E1BB2044C1F1CB30454221FB505562A23B604552A23B805542922B904522821BB0451231F
BC04562721BE04552621BF04522620C104552721C204532620C30451251FC505582A23C604562B23C704552A23C904552A23CA04542822CC04542520
CD0451221ECF044D201CD00453231FD204542822D305562E25D404552E25D604573328D704583529D804573127DA04573328DC04562F26DD04542A23
DF0552231FE00452231FE105532420E205532520E4054F201DE5044E201CE7054B1E1BE904491D1AEA04461C19EB04471C1AED053F1816EE043E1816
EF043B1615F004421A18F204391514F404341312F504391514F7043B1615F8043A1614F9043D1715FB04411917FC05391514FD04391514FF05341312
00066D2C2801066E2C2803066B2B2704057B332E05067B332E070664292509055F28240A065F28230C065C23210C065C23210E0555211F1006431B19
11064C1E1C1306612924140674302B1505692C271705732F2A190556231F1A0651211E1B055925211C065D27231E064A1F1C1F055D262221054F211D
2205652A25230563292525055F2B25260669342B280551241F29055A27222B06461E1A2C064C211D2D06662D272F055B2F2630065A2F2632064A251F
3406582C2435065E332936055930273705572C2439055E31283A054C2B223C055C30273D064F29213F06582D254006552B23420642221C430650231F
44064E211D4606401B18470653221F4906491E1B4A065824204B065525204C065B2A244E055527225006592822510651262053065429225405542B23
550550262056064B221D58055624205A064319175B063B15145D063110105E062E0F0F5F062F0F0F61062B0D0E62062B0D0E64052D0E0F65052C0E0E
67062B0D0E68062C0E0E69062E0E0F6B062A0D0D6C05451B186E06441B186F06491F1B7106491E1B7205512D2473064D241F7505522C237606512720
77064C221D79065225207A064D251F7C055325207E064B231E7F064F251F800549201C8105471D1A83064A1C1A8505411816860637131288062E0E0F
89062E0F0F8A053712128C06280C0D8D06300E0F8E053D15149005461C1991063C16159206491B1994054B1E1B96064D211D97054F211D9806542B23
9A064C211D9B0550221E9C06572A239E05532B239F05582E25A106583328A206543327A406553026A605532620A705582923A805522620AA06532922
AB06512620AC06522620AE0652231FAF064C1F1CB0064C1F1CB20652211EB406592C24B506542A23B605582B24B806522821B906532520BA0651231F
BC06552620BD06552621BF06552822C006542721C106532620C406562721C406562721C606542A23C706532A23C906532620CB0652221ECB0652221E
CD0652241FCF054F211DD006552922D205552A23D306573127D406583428D606573328D706563127D905573328DA06552E25DB05562E25DD06532420
DE0553241FE00653231FE106542620E205532520E4064D1F1CE5054D1F1CE7064A1E1BE805491E1BEA05481D1AEB05451B19EC06401917EE06421A18
F006391514F106361413F206341312F4063C1715F5063B1615F6063A1614F806411917F906411917FB06391514FC06391514FE05371413FF05341312
000762292501076F2D29030776302B04076C2C2706077B332E0807642925090779322D0A0770302A0B075F28230D086127230E07572220100757221F
1107421B1812074F1F1D14075E282316076B2D2817076D2C2818076C2C281A075823201B074A1E1B1C074F221E1E0750221E1F074D201D21074A1F1C
220759242124076C2D2825076D2E2926086C2F29280753282229075326212B074F221E2C074A201C2E07642E272F075C2D26310764352B32074D2720
34074D26203507562D243607572F263707572F2639076131283A075A2F263C075028213D075D30273F075A2F2640075529224107582D2543074A221D
45075925214607471D1A4707481E1B490750211D4A074B1F1C4C075626214D075728224F075627214F0756272151085C2B2453075A2D255407562B24
5607431C1957073E181659072C0F0F5A072F0F0F5B072C0E0E5C072E0E0F5E072B0D0E60072E0E0E610837131263072D0E0E64072F0F0F6507270D0D
67072D0E0E6807300F0F6908471D1A6B073613126C073A15146E07451A186F0750211D700750231E720746231D74074A271F750748251E770744211B
78074E241E7A074D251F7B074B241E7C0746201B7E07481D1A7F07461C198007471C1982074C1E1B83074A1D1A84073E1716860734111187072D0E0E
88073210108A07270C0C8C072B0D0D8D07260B0C8F072D0D0E900739131391073C1514930744191894074219179608431B189707461B19990751231E
9A075125209B075029229C075029219E0749271F9F07542F25A107563026A207553127A407543227A507513126A607543327A807502C23AA07512821
AB074E241FAC07532621AE074F211DAF074A1E1BB1074B1F1BB20755231FB307592923B507572A23B607552822B707532821B90752241FBA07552621
BC07552520BE07532620BF07552822C007532621C2074B1F1BC307542520C407572A23C607542A23C707562B24C807542922CA0752241FCB0751221E
CD074C201CCE0752231FD007542822D207552E25D308583428D507583529D507583529D807573328D807573328DA07573026DB07532822DD0752231F
DE0752231FE007532620E10752231FE3074D1F1CE4074D201CE5074B1E1BE6074B1F1BE807481D1AEA07441B18EB07401917ED07421A17EE073B1615
F007361413F107341312F207381513F4073B1615F507391514F6073D1715F807411917F907381413FB07391514FC07371413FE08311111FF07311111
000878332D0209642A2603086D2C280408762F2B060870302A0709702F2A09096D2D280A087A322D0B097A332D0D095F28230E085D2421100957221F
110953211E120957221F14095823201609622925170973302A19086B2C281A08742F2A1B085823201D084E211D1E0955242020085924212008592421
2208481E1B24085D272325096329252709632A25280867332A29084C241E2B094C221D2C084B201C2E094C211D2F09662D27300957282232095C3027
3309582E2535095329223609572C243808592F263908562A233B09542B233C084F2C233D094B26203F094D28214008592D254208572E25430843221C
440850231F460855231F4709461D1A49084C1F1C4A08481D1A4B094F201D4D095928234F085227215009562621510955262152085025205409391514
5509301110570835121259083110105A082D0E0E5B082B0E0E5D082D0E0E5E093111105F082C0E0E610937131262093814136409461A186509461B19
66084219176808471C1A6908471D1A6B093613126D084017166D094A1E1B6F084F221E7108542C247209512C237409522B2375084D272076094F2721
78084C241E79094018167B084B1E1B7C093713127E084219177F09461A1881094E1E1C81084A1D1A830842191784092D0E0E86083C161587093C1615
8909441A188A094219178B093312118D082A0C0D8F0934111190093F17169109451A18930951211D94084F201D9608431B1897094C231E980851221E
9A0949211C9B0851221E9C094E231E9E09502721A008573629A10959392BA208522F25A4094E3025A509533327A709533126A808533025AA09583529
AB08522A22AD0850221EAE09512520AF084B1E1BB0084C1F1CB208562420B308592B24B509562822B608552721B809532420B909552621BB09552520
BC09532621BE08552822BF08532721C009532621C209542620C309562A23C509542B23C608552B24C809532721C909532520CA0950221ECC0853241F
CD09542520CF09552922D008552A23D109583227D309583328D408583429D608563126D709583227D809562E25DA09542721DC0852231FDC0852231F
DE09542621E00853231FE10851221EE2094D1F1CE4094C1F1CE5084C1F1CE608461C19E809451B19E909401917EB093F1817EC093C1715EE09361413
EF08361413F1093C1715F2083C1715F4093C1715F509411917F608411917F708411917FA09361312FB09331211FC09311111FE08311111FF08301110
000A6D2E29020A7B332E030A652B26050A6C2B27060A76302B070A6E2C28090A7B342E0A0A6D2D280B0A642A250D0A6E2F290E0A5F2823100A5D2421
110A56221F120A54211E140A431B19150A5F2623170A662B26180A6F2E29190A682C271B0A6F2E291C0A6026231E0A4E201D1F0A562420210A4A1F1C
220A612723240A582421250A50221E270A6C2D28280A592722290A6B352C2B0A50251F2D0A52231F2D0A52231F2F0A542420300A652E27320A5F3128
340A4B261F350A4D2720370A592F26370A592F26390A5930273A0A582C243C0A6033293D0A4D2B223F0A562D25400A562E25410A5A2E26430A572E25
450A50231F460A4F211D480A3E1A17480A3E1A174A0A491E1B4B0A461D1A4D0A52231F4E0A532520500A4A1E1B510A3F1716520A3F1716540A341212
560A341211570A2C0F0F590A3A14135A0A3713125B0A3A15145C0A3814135E0A431917600A4A1D1A610A451A18620A4E1E1C640A401816650A3B1614
660A331211680A55211E690A481C196B0A4C1E1B6C0A4E1F1C6E0A5326206F0A512520710A562D24720A532C23730A45241D750A431B18760A451B19
780A361212790A3311117A0A3C15147C0A3D15147E0A3914137E0A391413810A301010810A301010830A331111850A270C0C860A2E0D0E870A2A0C0D
890A3915148B0A4D1D1B8C0A3E16158D0A3E17158F0A3210108F0A321010910A371312920A3A1514940A4B1F1C960A4F251F970A512721990A49221D
9A0A431A189B0A4E1F1C9D0A4F231E9E0A5527219F0A4A221DA10A522A22A20A4D2A22A40A4E2D23A50A503025A70A55382AA80A543629AA0A573026
AB0A552F25AC0A533327AE0A553529AF0A573428B10A562621B20A582A23B30A552A23B50A562822B70A542621B80A53241FB90A552621BA0A552520
BC0A522520BD0A552822BF0A522520C10A4E201DC20A582923C30A552922C50A562B24C60A562A23C80A52241FC80A52241FCA0A532420CB0A4D201C
CD0A542721CF0A572E25D00A552E25D10A583428D30A583429D50A563227D50A563227D70A552E25D90A532721DA0A532420DC0A53221FDD0A532420
DE0A532520E00A4E201DE10A4D1F1CE20A4C1F1CE40A481D1AE50A461C19E70A451B19E80A411917EA0A3E1816EB0A3C1715ED0A371413EE0A341312
F00A3C1715F10A3B1615F20A391514F40A411917F50A411917F60A381413F80A381514F90A351312FB0A311111FC0A311111FD0A311111FF0A301110
000B72312B010C73312B030C823630040B662B26050C662B26070B77302B080B6E2D280A0C6E2E290C0B652A250D0C652A250E0C7B332D100B612723
110B5D2421130B55211F140B55211E150B451C1A170B6C2D28180B672B261A0B6B2C271B0C682B261D0B5923201E0B56231F1F0B4F211E210B4D211D
220B4B1F1C230B682A26250C491F1B270C5C2622280B6D2E29290C6C2F292B0C6432292D0B5324202D0B5324202F0B4B211D310C652D27320B633229
330C64342A350B4A251F360B542A23380C552C24390B562E253B0C542B233C0B532B233D0C5D31273F0B5F3028400B4A271F420C5A2F26430B582C24
450B4A221D460C50231F470C4F211D480C54231F4A0C411A174B0B51211E4D0C3714134F0B4A1D1A500B3E1716510B351412520B2F1010540C56201E
560C421817570B391413590B3412115A0C5823205B0B491B195D0B4A1D1B5E0B3D1715600B461B19610B481C1A630B381413640B3B1414650B391313
660B351212680C56211F690C58231F6B0B4D1E1B6C0B4E221E6E0C56221F700B4D2620700C471C19720C461B19730B49211D750B361312760B2F0F0F
780B2A0C0D790C2A0C0D7B0C260B0C7C0C2D0E0E7E0C2A0C0D7E0B2F0F0F800B330F10820C341111830B2A0D0D850C2F0E0F860B341111870B2E0F0F
890B4017168A0C4017168C0C491D1A8D0B4B1E1B8E0C471E1A900B361212910C4A1E1B930B3D1615940B491F1B960B451F1B970B4F251F990B4B231E
9A0B50251F9B0B49201B9C0B4B201C9F0B461C19A00B582521A10B4F231EA20B522620A40C4F2720A50B4F2B22A70C542C24A80C583127A90B553629
AB0C4F2C23AD0B533327AE0C563227AF0C573529B10C512C23B20B562D25B40B582A23B50B522721B60C552721B80B552621B90C552520BB0B542621
BC0C552822BE0B542621BF0C50211EC00B4A1E1BC20B562B23C30C532A23C50C542922C60B532620C70B532721C90B52221ECA0B532420CB0B4E201D
CE0B552B23CF0C583228D00B583429D20C563227D30C563026D40C573328D50B573328D70B573026D80B532821DA0C52231FDC0C532620DD0C52231F
DE0B53221EE00B4D1F1CE10C4B1E1BE30B491D1AE40C471C1AE60B451B19E70B421A18E80B3B1615EA0B3D1716EB0B3A1614EC0B371413EE0B371413
EF0C3C1715F10C3C1715F20C411917F40C381413F50C381514F70B381514F80C331211FA0B321111FA0C321111FC0C301110FE0B301110FF0C311111
000C8E3C35020D74322C030D682D27040D823630060D662B26070D6E2E29080D6C2B270A0D6F2D290B0C7B342E0D0D6D2D280F0D7B332E0F0D7B332E
110D5C2722120D602623140D54211E150D55211F170D471D1A190C6A2C27190D672B261B0D6D2E281C0D6C2C281E0D7D332E1F0D572320210D4E211D
230D4C201D240D5A2421250D6F2D28260C52221E280C642A252A0D622A252B0D612E272C0D552A232D0D4A231D2F0D53231F300D481F1B320C572822
330D5C2D26350D64352B360D4A251F380D512721390D5C32283A0C562F253B0D592F263D0D582D253E0D61352B400D603128420D5C3128430D542A23
440D582C24450D4E2921470D4B201C490D5524204A0D3C17154B0D3815144D0D2E10104E0D361112500C361212510D341011520D371111540D3D1514
560D5C2722570D602824590D6327235A0D5D24215B0D5B23205D0D56201E5E0D531E1D5F0D481918610C3E1515620D3A1313630D3B1313650C471918
660D56201E680D6128246A0D612A246B0C56221F6D0D56211E6D0D56211E6F0D54201D700D58221F720D491C1A740D2F0E0F750D2B0C0D760D2A0C0D
780D270B0C790D2B0C0D7B0D2F0E0F7C0D2A0C0D7D0D250B0C7F0D2A0D0D800C311010820D3C1414830D311010840D2C0D0E860D461A18880C3C1514
890D491C1A8B0C3B15148B0D4019178D0C53231F8F0D4A1D1B8F0D4A1D1B910D451C19930D51231F950D4B231D960C4B1E1B970D441C19990D3F1716
9A0D491C1A9B0D4B1D1B9C0D4B1E1B9E0D471B199F0D451A18A10C4C201CA20D53221EA40C4F2720A50D4F221EA60D4A231EA80D4F2821AA0D512E24
AB0D502B23AD0D4E2921AE0D522A22AF0D553026B00D553026B20D4F2921B30D532B23B50D532D24B60D532721B80D522520B90D552520BB0C522520
BC0D562822BD0C542621BF0D4C1F1CC00D552721C20D542A23C30C532A23C50D552822C60D522520C70D51221EC90C52241FCA0C4D201CCC0C552922
CD0D572E25CF0D583428D00D573328D10D573328D30D573328D40D583228D50C573026D70D542721D90D52231FDA0D52221EDB0D542721DD0D51211E
DE0D4D1F1CE00D4B1E1BE10D4B1E1BE30D481D1AE40C471C1AE50D441B18E70D3B1615E80D401917E90D3A1614EB0D351312ED0D3C1615EE0D3C1715
EF0D391514F10D411917F20D411917F40D381514F50C381514F70D331211F80D311111F90D321111FB0D301110FC0D321111FE0D311111FF0D331211
000E863C34010E74332D030E76322C040E682D27060E833630070E672C27090E6B2B270A0E742E2A0C0E6D2E290C0E6D2E290F0E652A26100E7B332E
110E6E2F29130E5F2623140E5B2421150E53211E170E4E1F1C180E471D1A190F481D1A1B0E722F2A1C0E6B2D281E0F6D2D281F0E7A322D200E592320
220E50221E230E4D211D250E5C2522260E632824280E4F211D290E672B262A0E6B2C282C0F5C28232E0F4E25202F0E4D221D300E4E211D320F4F221E
330E5D2A24350E5A2F26360E5E3128380E552A23390E582C253A0E5C32283B0E542D243E0E5A2F263F0E4E2C23400E552B23410E5B3027430E5A2F26
450E582E25460E421C19470E52241F480E431A184A0E3E16154C0E3210104D0E3210104F0F3E1414500E3C1313510E371111530E421415540F59221F
560E642824570E682B26580E6327235A0E6125225B0E59221F5C0E6025225E0E521D1C5F0E4C1A19610E471717620E421616640E4C1A19650F4D1919
670E672E28680E642C26690E5F26226B0F6828256D0E632A256D0E632A256F0E592320710F381011720F330E0F740E300E0F750F370F11760E320E0F
780E300D0F790E2F0D0E7B0E2A0C0D7C0E2C0D0E7D0E3210107F0E3B1514810E331010810E331010830E441917850E431917860E491C1A870E4A1E1B
890E52221E8A0E4F251F8C0E5826218D0E4D1F1C8F0E4C1E1B900E421917910E471B19920E421A17940E4E1F1C960F401A17970E411B18980F361413
9A0E2B0D0D9B0E3612129D0E481C1A9E0F4D1E1BA00E4C1F1CA10F4C211DA20F4B201CA40E471B19A50E50201DA60E572520A80E4D261FA90E4E2720
AB0F4F221EAC0E522E24AD0F532C23AF0E4E2620B10E4E2720B20F4C2620B40E4D231EB50E4F251FB60F4C211DB80E542B23B90E522721BA0E522620
BC0E542621BE0E4E201DBF0E53241FC00F542922C10E552A23C30E562B23C40E532821C60E53231FC80E53241FC90F542520CB0F552922CB0F552922
CD0E562E25CE0E583428D00F563127D20E563127D30E573227D50E562E25D60E532721D70E53241FD90E52221FDA0E542621DB0F52221EDD0E4D201C
DE0E4E201DE00E4C1F1CE10F471D1AE30E451B19E40E441B18E50E3E1816E70F3A1614E80E3A1614EA0F351312EB0E351312EC0E3C1615EE0F3B1615
EF0F411917F10E411917F20E381413F30E381514F50E331211F70E311111F80E321111F90E301110FA0E301110FC0E311111FD0E311111FF0E321111
00107D3C330210833B33031076352D04108C3C350610672D2707107B332E09106E2E290A10672A260C10702C280D0F6C2E290E106C2E280F107C342E
1110662A26120F6E2F2914105B262215105E2522171054211E181054211E1A10491D1B1B107B322D1D1077312C1E106A2C271F0F6C2C282110632824
220F491E1B240F50221E251050221E26104B201C28104B1F1C2A0F6C2D282B0F6D2E292C0F5C28232D105D29242F0F54262130104C221D3210461E1B
331051231F3410652E27360F5F3228371063342A390F4E26203A105429223C10562E253E0F6031283F10532B23400F4F2C23421053252043105B2521
45104B1E1B460F441C1947104A1B194910481A194A10471C194C1054201D4D103F16154E0F401515501044181751104F1D1B52106125225410501E1C
55105F242157106B2C275810702D295A106426235C0F521D1C5D0F4D1A1A5E104A17175F1046141561103C1112620F461616631038101165104C1919
660F541C1C6810511D1B691057201E6B0F6828256D104C1A196E104116156F103A121370103D12137210300E0F730F330E0F7510320F0F770F2F0D0E
7810371111790F3610117B106226237C106125227D105B26227F1052231F800F401716821057221F8310481C19851050221E861057282287104E201D
890F48201C8A10491F1B8C104D231E8D0F4318178E0F4B1D1A9010411817910F491C1A921051221E94104B211D95104B201C970F431A1798104E211D
9A0F4319179B104A1E1B9D103713129E103D1615A0104C1F1CA110532520A210552721A40F431A18A610471B19A60F51241FA810471D1AAA10481C1A
AB10481B19AD0F532C23AE0F553227B010533126B010533126B20F4C2620B40F4B231EB510471E1AB61052231FB81050211DB90F502821BA10522620
BC10542A23BE0F4D1F1CBF0F572822C110532A23C210542A23C30F562A23C50F52241FC60F51221EC80F4D201DC90F542520CA10542822CB0F552922
CD10583428CE10573328D00F563127D10F563127D30F573026D40F572F26D510532520D70F52231FD910542620DA0F532420DB104F201DDC104D1F1C
DE0F4B1F1CE00F461C19E110461C19E310401917E40F3F1817E50F3B1615E710391514E80F391514EA103C1615EB0F3C1615ED103B1615EE0F3B1615
EF10411917F110391514F210381514F410321211F510311111F710311111F810301110F90F301110FA0F311111FC0F311111FD0F321211FF0F321111
001182413602117C3B320311813A32041177352E06117A342E0711692D2808117A332D0A1172302B0C116B2B270D116F2C280E11712E2910117C342E
11116D2D2813117C342E14116E2F2916115E252217115B2421191154211E1A1254211E1B114C1E1C1D115F28241E1175302B1F116A2C2721116F2E29
22115C2521241150221E25115E272326114E211D28116E2D282A1151211E2B124F211D2C116229242E11642F282F1155292230114F241F32114F221E
33114B211D35115E2B2536116332293711592E2639114A251F3A115429223B11562C243D11562E253F1162312940115C3027421154231F4311632824
44116C2F2946114F1D1B471165292549116F2F294A114A1F1B4C115C25214D11672A264E116129245011622924511177332D53116E2A275411682825
561180322E5711702C2858116E29265A116A27255B116124215D113E12135E1141121460124A161761113B111262113A111264124B181865114E1919
6611511A1A681165252369115B211F6B115C211F6D114C19196D114C19196F1148181771114B181872114C1919731142161575114216167611491918
7811501B1A7911541E1C7B116629257C115B24217D116026227F11662D2780115F2B2581115C2A24831157221F8511562420861155221E8811481B19
89114319178A11491C1A8B113C16158D114017168F1137131390113B15149111361212931141191794114F1F1C951237131297114E221D981147201C
9A1150241F9B11431B189D11441A189E11441917A0114A1C1AA1114F201DA2114A211DA4114A1F1BA61153221EA61153221EA811512520A9114A221D
AB12481E1BAC114C1D1BAE114B1D1BAF114D211DB111502C23B211502E24B4114E251FB5114E2921B6114B211CB81152231EB91151231EBB11522620
BC11542822BE11522A23BF11532721C111552B23C211542922C311522721C51150221EC61152241FC811532420C911542822CB11562E25CB11562E25
CD11573328CE11583429D011573328D211562E25D311552C24D411542621D51152231FD71153231FD91152231FDA114F211DDC114C1F1CDD114A1E1B
DF11461C19E011461C19E111451B19E211401917E411421A18E5113A1615E611391514E811341312E9113C1615EB113A1514ED11411917EE11411917
EF11381513F111381413F211331212F311321111F512321111F711301110F811301110F911311111FB11331211FC11311111FE11351312FF12391514
001285403602128140350313803F3404137D3C320612873A33071383393208126B2E280A1374312B0B138437310D136028240E126F2C2810126C2D28
11127C342E12137C342E1413672B2615126E2F2917125D252218125B242119135A23211B12441B191D1353211E1E126229251F12702F2A20136E2E29
2212702E29231257232025134A1E1B27124E211D2813451E1A29126E2D282A1250211E2C1353231F2D136A2C272F126D362D30125328223112552721
33135725203512642C263612582923371264342A39124F28213B124E261F3C13572B243E1354231F3E12592F26401361262341135B252143124D1D1B
44136A2A264612642824471374382F491377342D4A1271382E4B12813D344D138136304E138336304F13772E2A51127B332D5312782E2A54137B2F2B
5612712B285712712B2758126C28265A126425225B125E21205C124815165E124715166013692724611242141563124E1A1A64124B18186512511A1A
66124E1A196813571F1D6A13541D1C6B12571D1D6C135C211F6E126625236F13602321711358201E72135F22207413521B1B7413521B1B7612541D1C
7713501B1A7913511A1A7B1259211F7C13591F1E7E126828257F1358211E801260242182125A232083134B1A1985135E272386124A1B1988134B1919
89134617178A133711128C123512128D13280B0C8F132A0C0D9012300F0F91132A0C0D93132B0C0D94123C14149512371312971240181699133E1716
99133E17169B124C1E1B9D124219179E12441A189F13411816A112471C19A2134A1E1BA413461B19A513461B19A7134D1E1BA813481B19A9134D1E1B
AB12481E1BAD13471D1AAD13471D1AB013501F1CB1134F231EB21352241FB4124A251FB5124D241EB7134B231DB81253231FB9134F211DBA1350251F
BC134A1D1BBD1250221EBF1250251FC013532821C113552D24C31252241FC41352231FC6124D201CC713542621C913572E25CA12562E25CC12583428
CD13563227CF13573328D012573328D112552E25D313532420D41352231FD61252221ED712542721D81252231FDA124D201CDB124C1F1CDD13461C19
DE12461C19E013411917E112401917E3133B1615E413391514E512391514E712341312E8123B1615E9123D1716EB123B1615EC12411917EE133A1514
EF12391514F113321111F212321211F312311111F512321111F712311111F812311111F912331211FA13311111FC12311111FD13381514FF12391514
001491493C01148D463A03148340350414803E3405147D3D330714823A3208147E36300A146D2F290B14702F2A0D1476322C0E145E27231014702C28
1114732E2A12146C2D2814146D2D281514672B2617146E2F2918145B25221A145923201B1455211F1C1456211F1E145A24211F14722F2A21146E2E29
2214682B2624147D332E25145923202614471D1A28144F211D2914471E1B2B1452221E2C145C26222E14672B262F146C2F2930145E2A24321449221D
341452231F35144A201C36145A262238146332293914592E263A145A2F263C144D201D3D1454221F3F146B2B27401476322C41145D232143146F2F29
44148337304614823931471476372F4914863A324A147D322D4C148B35314D14752C294F146526235014642522511465242352146927255414712A27
5514662623571460222058144515165A144D18185B14541C1B5D14732C285E147A302C5F148F3B3561146F292662145C201F6314551C1C6514531B1B
66146B252468148E3E366A14712C286A14712C286C147C372F6E147D322D6F1469282570146F2B2872145F21207314581E1D7414571E1D76145B1F1E
7814511B1B7914501B1A7B14551C1C7C145B1F1E7D14541C1C7F145B211F801459201E82144C1A198314491918851454221E861447181787143C1313
89143910118A14340F108B14300D0E8D14310D0F8E142B0C0D9014270B0C9114290B0C9214280B0C94143310109514260B0C9714300F0F99142C0E0E
9A143913139B143814139D143E16159E143713129F143F1715A114461A18A214481C19A4143B1615A614491E1AA7144D211DA814471D1AA914421917
AB14481C19AD144E1F1CAE144F241FAF1449211CB014451B19B2144D1F1CB41449201CB51446201BB7144C2720B7144C2720B9144E251FBA144A1E1B
BC14441A18BE14491C1ABF144E201CC0144E221EC214562F26C314542C24C414542922C614532420C714542822C914562E25CA14583428CC14573328
CD14563026CF14573127D014562F26D214532520D31452231FD41452221ED61453241FD71451221ED9144E201DDA144B1E1BDB144B1E1BDD14471D1A
DF14421A18E0143B1615E1143F1816E314391514E414361413E6143B1615E7143D1716E8143B1615EA14411917EB14411917ED143A1614EE14361413
F014321111F114311111F214311111F414301110F514311111F614311111F814321211F914311111FB14361413FC14391514FE14381413FF14351312
0015974E4002158F473B02158F473B0515834036051583403607157C3931091579352E0A158B3B340C156E2F290D166D2E290E1682363010156F2D28
1115712D2913156C2D2814157C342E15156D2D2816166D2D2818156E2F2919155B25221B155923201C1554211E1E15431B191F1561272321156B2D28
23156E2D2823156E2D28251578312C271656221F2815552420291552221F2B156B2B272D1551211E2D1551211E2F1561292431156631293115663129
331651272135154D211D3616471F1B37164C211D391564332A3B165D24213C155B23203D15712E293F1565272440155A211F42157C342E43157F322D
44157E362F46158B3C3448158A353049165F23214A165E21204C156224224D166927244F165A1D1D50156C27255116632422521569272454166D2826
56154D1A1957155C201F591563212159156321215B156A26245D157C302C5E157F312D5F157D2F2C6116621F1F62156E2625641565222165165E201F
671662222168158738326916782C296B157C2F2B6C158836316E16722F2A6F156C2926711680322D721564232173166B30297415591D1D76154F1A1A
7816591E1D7916581E1D7B15581E1D7C15591F1E7E15551D1C7F1561232180156223218216531D1C83164B19198515571F1D86154917178715431515
88153911128A15370F118B152D0D0E8D15330E0F8E16360F109016310D0F9116300D0E9316320D0F9415230A0A9615260A0B97152A0C0D98152D0D0E
9A152C0D0E9B153411119D153311119E15331211A0153E1715A1163E1715A315471A18A415451A18A515411816A616481B19A8164E211DA9164F211D
AB15461A18AC154E1E1BAE164B1E1BAF154C221DB116502720B215461B19B3154C201CB5164E1F1CB6164B1E1BB816481D1AB9154C231EBB1650251F
BC154F201DBD154B1E1BBF154A1D1AC1154B1E1BC216461B19C3154B221DC515562D24C615552922C715552922C915583428CA15583428CC15563127
CD15563227CF16562E25D015552C24D11653231FD31552231FD515542620D61552221ED7164D1F1CD8154D1F1CDA154C1F1CDC15481D1ADD15451B19
DE15431A18DF163D1715E116391514E316341312E415341312E6163B1615E7153B1615E816411917EA15411917EB15391514EC153B1614EE15341212
F016301110F115311111F215311111F415311111F515311111F716321111F815321111F915331211FA15371413FC15391514FE15351312FF15321211
00179F4F4101169C52420317954D3F04178F473B061786413607167B3C3209177D3B320A1676332D0B1775332D0C1673312B0E17692D28101778322D
11166F2D2912176E2D281417702D2915167C342E16177C342E18167C342E1A165C25221B175C25221C175B24211E1753211E1F1755211F21176F2D28
2317722F2A24166D2D2825176D2D28271656221F28164F211E2A175825212B1750221E2C175A25212D176C2C282F1751221E3017682B2632175C2823
331765322A341749231D3617572621381756221F39176428243B17732E2A3C176B2A263D16752E2A3E176324224017702D29411778302B4317853530
441688363146176E2A2747176B282549175E22204B1782312E4C17752C294D176825234E17561D1C4F175C1E1E5117531A1A531669272454177B2D2A
551773292757175D1D1E58166C27255A176823225B1754191A5D174F17195E1750171960176825236116621F1F62176F292663165C201F65176D2926
6717762D296817712A276A1786332F6B166C26246D178540366E178942376F17853932711680322D72167D322D74176B322A7517551F1D7617521D1C
7717501A1A7917541C1C7B176121207C17591E1D7D17541D1C7F1766262380177A312C81176725238317591F1E8416531D1C8617521A1A8717591E1D
88174316168A17320E0F8C162F0D0E8D173710118E17300D0E9016310D0F91172C0C0D93172E0D0E95172F0D0E95172F0D0E97172A0C0D9816240A0B
9A17290B0C9B17290B0C9D17260B0C9E17290C0D9F172B0D0DA1173B1514A2173A1514A417491C1AA617461A18A716491B19A8164E211DA9174E201C
AB174A1F1BAD17441A18AE164B1E1BAF17491E1BB1174C231EB217502620B417461A18B5173F1816B7174A1E1BB7174A1E1BB917461F1BBB17491E1B
BC164D231EBE174A1D1ABF17481C1AC1174C201CC216461B19C317491D1AC4163B1614C6173B1615C817512620C917573127CA17573328CC17573328
CD17573026CF17532721D017532420D11752231FD317542621D41752231FD6174D1F1CD7174C1F1CD8174A1E1BDA16461C19DB16481D1ADD173E1816
DF173D1716E017391514E117361413E3173A1614E4173D1715E5173C1715E717411917E817411917EA173B1615EB17371413ED17321111EE17311111
EF17301110F117311110F216301110F417321211F517321111F717341312F816331212F916381514FB17371413FC17331211FE17331211FF16331211
0018AD4F440118A14E4203189C50420518944A3D0518944A3D0819813F3508188241360A187D3B320B18833B330D188D3C350E198C3C350F18682D27
111879332D121862292514196C2C281519722E2A17196C2D2818186D2D281A187B342E1B186C2E291D185B23211E185822201F1854211E201855211E
221876302B241876312B25186A2C2726186B2C272818582320291956231F2A1850221E2C18461E1B2D185E26222F194E211D31195E272332186C2F29
3419652C2635184D221E361859221F37186A2E2839186526233B185D23203C18732D293D185A211F3F186C2B274018712D294118742E294318833530
4519672724461865252347186C282549186D2A264A18732C284C18591D1D4D18551A1B4E184B161750184E171851184C17185218551A1B5418672322
55185C1F1E571865212158186220205A184714165C194E16185D18571A1B5E18611F1F5F196F2725611965252362187F2F2C6319993B366619813831
67187A302B6818772E2A691880302D6B18702E296C186F2B276D186C28256F18893A33701985332F721887363174188D3A347518762E2A7619602220
7718541B1B7918571C1C7A185E201F7C19722A277D185C201F7F186825238018722C28811874322C831869262485184D191986183D12138818511A1A
89184B17188A184314158C18380F118D183E11138F183A10119018310D0F91193911129218350F109419300D0E96183610119718350F109918250B0C
9A19280C0D9C18270B0C9D182B0C0D9E18240A0B9F182C0D0EA119300F0FA218361212A4183F1816A618431A18A618431A18A819451B18AA19471D1A
AB1848211CAD18471C19AE184A1D1AAF18481C19B1184C201CB2184D221DB4194E251FB518421817B6183C1715B7184A1C1AB91851231FBA184E2720
BC184C241EBD184A211DBF184F201DC0184A1D1AC118461B19C3194F211DC51951221EC618371313C718351212C9184A1E1BCA18552E25CC18573127
CD19552C24CF18532520D01852231FD218542520D31853231FD41851211ED6194B1E1BD719491D1AD818481D1ADA18461C19DB18441B18DC183F1816
DF183A1614DF183A1614E118341312E218391514E4183C1715E619411917E719391514E818391514EA18381413EB18351312EC18321111EE18311111
F018311111F118311111F218311111F418321111F518311111F618351312F819381413F918381514FB19351312FC18351312FD18331211FF18331111
00198A3C340219AB5245031AAD52450519994E40061A974E400719894438091A7D3E330A198140350C1A7D3C320D1A7D39310E198C3C35101A78332D
111A682D27121A813530141A652B26151A6D2C2817196C2D2819196D2D281A1A6D2D281B1A692B271D195E26221E1A5F2623201A57221F211A55211F
2219481D1A2419602924251A5F2824261A722F2A281A682B262A1A5923202B1A471D1A2C1A5524202E1A4C201C2F1A6D2C28311A51211E321A622924
341A77342D341A77342D361A7A312C371A622523391A6324223A1A521C1B3C1A6424223D196A27253F19732D2940197E322D421A772E2A43197C312C
441A933934461A8B3A33471A863530491A742A284A19581C1C4C194715164D1A5F201F4E194D1618501A612120511A782B29531A782B29541A4C1919
561A571C1C5719541B1B58194E17185A194012135B1A4915175C1A6723225E1A84322E5F1A85332F6119652523631A8D39336419A3483E661A873E35
661A873E356819742A28691A8737316B1A6724236C1A6B25236E1A6524226F1A83302D701A772B28721A883731731A752D29751A612120761A632221
78195D201F791A6424227B195F201F7C19722A277D19722B287F19561E1D8019632321821A561C1C831A4E1819841A4E1718861A4B1718871A4F1819
891A571D1D8A193D13148B1A4215158D1A4916178F1A4815169019431415911A4C1819921A411415941A381111951A381112971A3E1314981A411415
9A19280C0D9B1A3711119D1A3310109E1A2D0E0E9F1A2D0D0EA11A2E0E0EA31A3A1413A419421817A51A3E1615A71A4B211DA819451B18AA1A4E221E
AB1A4E231EAD1A4A201CAE1A481D1AAF1A471B19B11A4B1E1BB21A53241FB41A4F231EB519441B18B619451A18B81A451A18B9194B1D1BBA1A451B18
BC194A2720BD1A512922BF1A4D2620C11A4C211DC21A471C19C41A4C1E1BC41A4C1E1BC61A491D1AC71A4A1D1AC91A461B19CA1A471C19CB1A391413
CD1A542721CF1952231FD01953231FD21A52221ED21A52221ED41A4E201DD6194B1E1BD71A461C19D91A451B19DA19441B19DB1A3B1615DD1A3A1614
DE193A1614E019341312E11A3C1715E31A3B1615E41A401917E519401917E719391514E8193C1615EA19351312EB1A311111EC1A301110EE19301110
F01A331211F11A331211F219331211F419311111F51A391514F71A371413F819381413F91A321211FB1A321111FC19321111FE1A311111FF1A311111
001B9C433B021B933F37031B8F3F37041BAD5245061BB35F4D071B9C5242091B8E473B0A1B7A3D320C1B813F350D1B7D3D330F1B7C3730101B873B33
111B79342E131B7E352F141B7F352F151B672C27171B712D29181B6E2C281A1B7C342E1B1B6D2D281C1B692B271E1B692D271F1B5F2623211B56221F
221B55211F241B4A1E1B251B77312C261B622925281B692B272A1B7C332E2B1B5823202C1B4A1F1B2E1B4D211D2F1B4D201D301B6C2C28321B6A3029
341B74332C351B6D2A26371B602220371B602220391B521C1B3B1B6725233C1B591F1E3D1B6A2A263F1B7E322D401B7A302C421B893631431B7A302B
441B883731461B7D312D471B7D302C481B702C284A1B6824234C1B7329274D1B541B1B4E1B632221501B8A3430521B82302D531B86312E541B7E342E
551B7E2F2C571B5B1E1D591B762A285A1B531D1C5B1B6A26245D1B993A355E1B86332F601B8B3732611B994139621B954339631B97463B651B8D4A3C
671B8A4137681B843D34691B873C336B1B82312E6C1B6D28256E1B551B1B6F1B662121701B772928721B7B2E2B731B6A2523751B622120761B642322
781B662523791B6224217B1B8739327C1B80362F7D1B7E322D7E1B6F2826801B561B1C811B541C1B831B4D1818841B4D1819861B4B1818871B511A1A
891B551C1C8A1B4A17188B1B4E18198D1B4515158E1B3F1314901B421415911B421415931B3A1011941B3F1113951B461516971B431516991B3E1314
9A1B3F14149C1B3F15159C1B3F15159E1B300F0F9F1B2F0E0FA11B310F10A31B2C0D0EA41B321010A51B381313A71B4F201DA81B4B211DAA1B491F1B
AB1B3F1D19AC1B49201CAE1B44201BB01B421917B11B4C1E1BB21B491C1AB31B4C201CB51B4B1F1CB61B4B1D1BB81B421817BA1B4C1D1BBA1B4C1D1B
BC1B4B1E1BBD1B4B211DBF1B4B251FC01B502721C21B4B221DC31B4A211CC41B532520C61C4A211CC71B4D1F1CC91B401716CA1B361312CC1B451B19
CD1B3D1715CE1B4E211DD01B532620D11B52221FD31B4D1F1CD41B4C1F1CD61B451B19D71B471C1AD81B451B19DA1B3B1615DB1B421A18DD1B371413
DE1B351312E01B3C1715E11B3C1715E21B3B1615E41B411917E51B391514E71B381413E81B351312EA1C301110EB1B301110ED1B301110EE1B311111
EF1B331211F11B311111F21B321111F41B3A1614F51B391514F61B361413F81B331211F91B331211FA1B321111FC1B311111FE1B311111FF1B301110
001C8B3C35021D9E443C031D903E36041D923E37061CA04E41071DA75144091D9C50420A1D974E400C1D8341360D1D8742370E1C7C3C32101D7D3A31
111D853C33131D813731141C7C342E151D7A332E171C712E2A191D6F2C28191C6F2C281B1C7C342E1C1C6D2D281E1D692C271F1D7A332E211D602623
221D5D2421241D54211E251D491D1A271D77312C281C6D2D282A1D6E2D282B1C732F2A2C1D6328242E1D5724202F1C51221E301D71322B321D5B2220
341D7D322D341C772E2A361D833831371C8D3833391C5A211F3B1C5A201F3C1C6323213D1C742A283F1C8C3632401D924239411D9B463C431D994D3F
441C904439451D853932471D782D2A491C7029264A1C6621214B1C6520204C1C7129264E1D8E3732501C7C2F2B511C85312E521C923733541D933934
551D7C2F2B571D8B3531581D772D2A5A1D80312D5B1D8B37325D1C86322F5E1D9438345F1D933833611C84322E631C93443A631D874036651C92483B
661D7E352F681C954A3D6A1D963A356B1D953C366C1C86322E6E1D561B1C6F1D591B1C711C6F2625721D60201F731C88312E741D742726761C782B29
771D642321791D7E2F2B7B1D81312D7C1C7A2E2B7E1D5E1E1E7F1D52191A801D471516811C4F1819831D491517841C4E1618861D4F1919871C5E201F
891C4E19198A1C4614158B1D4312148D1C4716168E1D471416901D401113911C3D1213921D3A1011941D390F11961D350E10971C401314981D411214
9A1D4A16179B1C4818189D1D4015159E1C411615A01C2F0F0FA11D3B1213A31C2D0E0EA41D3B1313A51D321010A71C441917A81C4A211CAA1D4A1F1C
AB1D4A241EAD1C461F1BAD1C461F1BAF1C421C19B01C461B19B21D491D1AB31C4D1F1CB51D4C221DB71D52201DB71C4B1D1AB91D481B19BB1C4A1D1A
BC1D4D201DBE1C4E211DBF1C4C251FC01D4B261FC21C502821C31D50231FC51C4B211DC61D4D221DC71C4D211DC91D4C241ECA1C411816CC1C441A18
CD1C481C1ACF1C4C1F1CD01C52221ED11D4B1E1BD31D4B1E1BD51D481D1AD61C481D1AD71D421A17D91C3B1615DA1C421A18DC1C381413DC1C381413
DE1C381413E01C3C1715E11C3B1615E31D391514E41C391514E51C3B1615E71C351312E91D301110EA1D301110EB1C301110ED1C311111EE1D321211
F01D331212F01D331212F21D3A1514F31D381513F51D321111F61C331211F81D321111F91D321111FA1C331211FC1D321111FE1C311111FF1C311111
001E954038021E8A3B34031E923F37051E8F3D36061E913E37071DA75144081EAC52450A1EA756470C1E944A3D0D1E8442370E1E854036101E7D3C33
111E7D3B32121E863C34141E873932151E6D2F29161E79332D181E672C271A1E6E2C281B1E742E2A1C1D7B342E1E1E6D2D28201E7A332D201E7A332D
221E602723241E53211E251E54211E261E451C19281E6F2E29291E6C2D282B1E6E2D282C1E6D2D282D1E5B24212F1E7E3E33301E7B342E321E77302B
331E8E3933351E924239361E813831371E9C4139391E9A453B3A1E863E353C1E4D1C1A3D1E6626233F1EA3483E411E974B3E421E9A4F40431E964D3F
441E903A34461E6B2825471E622221491E712A274A1E732B284B1E752C294D1E9037334E1E963935501E7C302C511E8D3631531DA03D38541E913833
551E81312D571E923A34591E9B493D5A1E9E4B3F5B1EA14F415C1E9B443B5E1EAB49405F1EAA473F611E9F473D631E8C3F36641E9C433A651E973E37
671E95443A681E913F376A1E8E36326B1E8E36326D1E802E2C6E1E551C1C6F1E4E1618711E702625721E5C1F1E741E6C2624741E6C2624771E792D2A
781E632522791E7C2E2B7B1E792D2A7C1D82332E7D1E6523227F1E5D1D1E801E481516811E52191A831E52191A851E4D1718861E451315871E491517
891E4513158A1E4A14168C1E4212148D1E4513158F1E451415901E411113911E3C1012931E3B1012941E3B1012951E3D1012971E3C1012991E391011
9A1E4013149B1E4113149C1E4B18189E1E3E14149F1E3A1212A11E371111A31E381112A41E3B1313A51E361212A71E391413A81E3F1615A91E491E1B
AB1E4D2720AC1E4F2921AE1E46221CAF1E46201BB11E47221CB21E4B1D1BB41E502620B51E4B231DB61E421F1AB81E4B1D1AB91E431917BA1E461A18
BC1E4C1E1BBD1E4C1F1CBF1E481D1AC01E481C1AC21E4B201CC31E4D201CC41E4E201DC61E4C1F1CC71E4F211DC91E4D231ECA1D4B1E1BCC1E421917
CD1E431917CE1E3F1716D01E50201DD21E481D1AD31E471D1AD41E471C1AD61E431A18D71E3B1615D91E3B1615DA1E391514DB1E351312DD1E3C1715
DE1E3B1615E01E401817E11E411917E21E391514E41E391514E51E341312E61E321111E81E311111EA1E311111EB1D311111ED1E321111EE1E321111
EF1E341312F11E391514F21E381514F31E361413F51E351312F61E321111F81E321111F91E311111FA1E311111FD1E321211FE1E351312FF1E381514
001F8B3C35011F9B423A031F913E3704209841390520893B34071F933F3709208B3C350A1F9E50420B1FAD5B4A0D1F91493C0E1F8B453910207D3E33
111F813F34131F863C34141F75332D161F6F302A171F74312B181F8638311A1F722F2A1B1F6E2C281C1F76302B1D1F6C2D281F1F6D2D282120692C27
231F6127232320632A25251F54211E262054211E281F5C25212A1F712F2A2B20742F2A2C206D2D282D207D38302F208C3933311F8B383332207D332E
331F8B39333520A04B403620A74C41371F8C3D35391FB34F443A1FA3453D3C1F551E1D3D1F742B283F1FA1493E401FAB5647411FA65A48431F943D36
441F973A35461F7E2D2B471F86322E491F9138334A1F9139344C20953C364D1F7B2F2B4E1F8B34304F20722927521F9438345320943B35541F9B3C37
5520993E38571F934239591F9E4E405A1F9244395B1F933E375D1F9941395E20A0493E5F1FA54E41611FAB53456320954138641F903732651F9E3C37
671F973F37681F83342F691F8A33306A1F7D2E2B6C2088322F6E1F7028266F1F641F1F7020672221721F7C2B2973207329277520893832761F84322E
78207C362F79208D38337B1F923A347C208834307D1F7D2E2B7E1F6220208020551B1B811F641F20831F5A1D1D84204C1617861F451415881F461415
89204814168A204613158C1F4312148D1F4715168E1F481617901F3E1112911F3C1012921F3A0F1194203E1112961F42121497203D1012981F451415
9A1F4012139B204214149D204314159E204B18189F20451616A120361011A3202D0C0DA420320E0FA51F3B1213A71F411615A81F3A1413AA1F451A18
AB20381312AC204A1E1BAE1F502620AF1F46201BB12047211CB21F49211CB4204B231EB5204C231EB61F522721B81F4F201CBA1F431917BA20471B19
BC1F461A18BE1F491D1ABF204A1D1AC01F451B18C11F471B19C3204C211DC52050221EC620481C19C81F4B201CC91F4D201CCA1F481F1BCB1F502821
CD1F471C19CE1F3F1816D020461B19D11F491D1AD31F471C1AD5203D1716D5203D1716D7203B1615D920351312DA1F351312DB1F361413DD203B1615
DE203F1817DF1F401817E11F391514E31F381514E41F341212E61F311111E71F311111E81F301110E91F311111EB1F331211ED1F321111EE20391514
EF1F381514F11F381413F21F351312F420321111F51F321111F720311111F81F311111FA1F311110FA1F311110FC1F321211FE1F391514FF1F381413
00218B3D350121843A320321923F3705219C433B0621853A3307219A423A0921923E370A218A3C340C21A24F420D209C52420E219A504110218E473A
11217B3D3313217F3E341420833B3316208D3C3517218D3C35182174322C1A206F2F2A1B2173312B1D216E2C281E217A312D1F216B2C282120692C27
2221692C2724216229252521612723272155211F282155211E2A2174302B2B2178342D2C219243392E208A39332F21732E2A302180352F3221994A3E
33207D383035219342393621913A3437217B2C2A39216121203B216C29263C2179302C3E21933C363E21933C364020A1504241219F473D4321732C28
4421993B36462081302D47208B353149219637344A219D3B374C20953C364D21772B294E207B2D2A502084302D512180342E5221963E3754218D3D35
56209D443B5721AB5B4958209A4E405A209C4F415C21A756465C20A252435E2194463B5F21A6443D6120A34B40632199453B6320954138652081312D
662184342F68218E363269217C2D2A6B206723226C218C35316E21792B296F21732927702067222172208D312F74218C3B3475219143397621883E35
78207C362F79218638327A2180332E7C208834307D207A2D2A7E2070272680219237338121812E2C83214B161784204C16178621551A1B88215B1D1D
89214A15178A214915168C214915168D214B15178E2145131590214112139221350E1093213D101294203E111296213B101197214111139921421214
99214212149C214414159D213B11129E213A10119F21401314A121421314A321330F10A4212C0C0DA521300D0EA6212F0D0EA8202F0D0EAA212A0B0D
AB212E0D0EAC21351111AE204F231EAF21552520B12047211CB2214E2820B3214E2B22B5213F201AB6214E2A22B82145201BB92051201DBB214A1D1B
BC20471C19BD20461B19BF21491C19C1204A1D1AC221471C19C3204C211DC52050221EC6214B1E1BC821491C1AC921481C1ACB214E1F1CCB214E1F1C
CD214B211CCE214C201CD021491C1AD121451B19D320491D1AD421471C19D521391514D721391514D921351312DA213C1715DC213B1615DD203B1615
DE21411917DF20411917E121371413E321311111E420311111E621301111E721311111E820311111EA21311111EB21311111ED213A1514EE21391514
EF21361413F120351312F221331211F421321111F521311111F721321111F721321111F921321211FA21341312FD21341312FE21331211FF20351312
002285393201228A3C340222873B340423873B33062294403807228D3D3508239540380A228E3D360B22903E360D239240380E22AA57471023A85747
11228F473B1222803F35142283403515227D3C33172277352E18228C3C3519238A3C341B23692D281C2275322C1E226E2C281F2279312C2123692C27
22226D2D282322692C27252261292427225B2421282255221F29225F29242B2272322B2C2294453A2D228739322F228E4439302393453A322293463B
3322AE4F4335229E443C372266232238225C1E1E39227728273A23A8463E3C239C483D3E227B2F2B3F229A3D374022AD4A41422286363143229B413A
4422933A3546236F28264722772A2849228C312F4A229534324B227F2B2A4D2288332F4E2284322E4F22993F38512398423952229139335423A55143
55229A4F4057229F56455822A0534459229C4C3F5C22BC63505C22BC63505E2297493D6022973A356122AE50446222A04C406423AA5144652296473B
6722863932682284332E69227A2D2A6B228A34306C22983B366E227B2E2B6F2285322E71228E363272229D40397322903E3675228E483B76228D463A
7822884538792291463A7A23AB5C4A7C228638327D23903D367F22712A27802382322E8122772C298322591B1C84224B1517862256181A8822622120
892251191A8A224B16178C224D17188D23591C1C8F2242141590224D171891224E1718932340111395223D10129622411113972240111398223E1113
9A234413149B223E11129C223E11139F22391011A023421314A122371011A222431415A422381112A5223C1413A722340F10A8222F0D0EA922340E0F
AB22280B0CAC232F0D0EAE2252211DAF22471C19B022511F1DB2234C221DB3224B261FB522522D24B62246271FB822512821B9224D231EBA2250241F
BC22421B18BD223D1715BF22471A19C022431817C2224A1E1BC3224D201CC422451A18C6224A1D1AC7234B1D1BC922451B18CA224F201DCC23481D1A
CE224E251FCF224E231ED0234D231ED122481C1AD322481C1AD422401817D522471C19D722361413D822351312DA233B1615DB233F1816DC223F1816
DF223D1716E022371413E122331211E322311111E422321111E522301110E622311111E822331211E923331211EB22361413ED22381513EE22361413
F022351312F122331211F222331211F423301110F523311111F622311111F822311111F923391514FA22391514FC22341312FD22331212FF22371413
00248E3B3501238439320324863A330523873B3306248439320724923F3708239540380A24863A330B249D443B0C24923F370E248C3D350F23A15243
1124AE5C4A13238341361424874338162481403517247B3C3218237B362F19238A3C341B2477332D1D248135301E23662A261F24642925202378312C
22237A332D23236D2D282524692C272723602723282481352F2A23893A332B239F443C2C24873C342E248D473A2F247A3C32302393453A3224A54A3F
3424B64741352382312E362473252538235D1D1E39237327263A24A3453D3C239C483D3D2487322F3F23B048404023A3423B4123AA453E4323953D36
442482312D46236F282647235B1F1E49249937344A249135324B2486312E4D238E37324E23913B3550248F3C355124A64B405323933F3754249D483E
5523934C3E5724AA5B49582491483B5A23A456465B24B865505D24934C3E5E238C3F366023A1473E6124A35444632497473C6423AA5144652498473C
67249C3E3868249237336923752A286B237D2E2B6C239239346E238638316F238937327024943D367224B64F447423A24D417423A24D4176239B5141
77249757447923924D3E7B249853427C238C43387D23903D367F24863530802485342F82237D2D2B8324732A27852347131586244E16188724561A1B
89235D1E1E8A246420208C2353191A8D244C16188F2353191A90235018199123531A1A922349151694243B101295243D101297233B101298243B1011
9A244012139B243F11139D243A0F119E24390F11A024401113A123370F11A2233B1012A424491717A523481717A623481717A824310D0EAA24300D0E
AB242E0C0EAD232F0E0FAE24310E0FB024481B19B1244E211DB224532721B424543026B5244E2F24B6234A261FB82449221DB9244E251FBB23552822
BC244C231EBD234E241EBF24431B18C123471B19C1244C1F1CC323481D1AC523491E1BC6234A1D1AC8244D1F1CC9244C211DCA244D201DCC23481D1A
CD24491C1ACE24491D1AD0244A201CD12450231ED22450201DD4244B1E1BD6244B1E1BD724461B19D9243A1614DA243F1816DB24411917DD243C1615
DE24371413DF24331211E124311111E224311111E424311111E623321211E724321111E924391514EA24391514EB24381514EC24361313EE23321111
EF23351212F023331111F224311111F323311111F524311111F623311111F824391514F923391514FA23361413FC24371413FD24381514FF24451B19
00258C3C350225933D3703258A3B3404258539320625873B33072584393208258D3D350A259640390C259540380D259440380E25923E370F258A3C34
1125A14F421225B55F4D1425924A3D15258D463A172582413618257D3C331A25843C331B258339321C2579342E1E2580352F1F2576322C21256A2B27
2225752F2B242579332D2525702E2926257D342E282579322C2925893A332A25BB54482C25A34F422E259A51422F25803E3430259044393125963E37
342581312D352568222237257C2D2A38257A2D2A3925983B363A25A3423B3C259B3B363E25AD433D3F2594393440259F3D384225943A3543258B3430
442582302D46256D27254725772B29492584312E4A257E2E2B4B2585312E4D25A23D384E25B4453F5025953F3751259B433A5325803C33542592443A
55259F4F41572594534258258E4A3C5A259E55445B25AC5C4A5C25C26D565E25974D3F5F25A550436125AA59486225A858476425A5544565259E483E
6625A1423B68259538346A259D40396B25963C366C259F463D6E258E3F366F258D3C347125A33F3A72259B3F387325A04B3F75259E53437725945543
78259F5D4879258E503F7A259F5B477C259F59467E258941377F25934138812593383482258D353183258E353184257D2E2B862567232287255D1F1E
89258A332F8A257428278C255E1E1E8D25591C1C8F25511A1A90256220209125601F1F93255D1E1E94254E18189525511719972543131498254F1718
9A254715169B253E11129D253F11139F253A1011A0253F1113A125451415A2254A1717A4254B1818A525481717A6253B1112A8253A1112AA25310D0F
AB252E0C0DAC252E0C0EAE252C0C0DAF25391212B1253E1816B2254A1D1AB4254A251FB525502C23B625532E25B8254B271FB9254B241EBB2548251E
BC2547221DBE2546201BBF254F241FC0254B1D1BC2254A201CC3254A1E1BC425451B18C625461B19C825491D1AC825491D1ACA25471E1ACC25431A18
CD25441A18CE254A1D1AD0254F211DD2254A1D1AD3254B1E1BD4254A1D1AD6254B1D1BD7254F201DD925311111DA253F1816DB25391514DD25371413
DE25331211DF25311111E125301110E225311111E425331211E525321211E725341312E825391514EA25381413EB25351312EC25331211EE25321111
EF25321111F125311111F225311111F425321211F525351312F725381413F825341312F925331212FB25371413FC25381514FE25461C19FF25401917
00268E3B3501268B3B3403268D3A340426933E3706268A3C340726853A330926883B330A278439320B27923F370D279A423A0E269A423A10278D3D35
1126A1493F1326B25B4B14269A50411526944C3E17278D463A182681403519278240351B277D3B321D267C352F1E27813731202677322D202780352F
2326752F2B24266A2B272527893A33262686383228278339322A2796443A2B279C52422C27AC5C4A2D26B15D4B2F2687423730268D3A343227A8423C
3327973B36352764212136277D2D2B38269C4039392686342F3A2688332F3C279D3B373D269038333F269237334026A23D384126BA48424326903732
45279C3A36462681302D4827A33E3949269B3A364A269035314C269437334D2686312E4E26C04A445027A7473F5127A5453D53279B493D542693483C
5527A55B495727AE6B5258279256435A279D55445B26A153445D27A25A475E26BA675160269F504261279C4C3F6326B9604E6427A056456526A34D41
67268E373268279741396926A8443D6B26A44F426C27923F376D278F3F366F268A393371279338347226A8493F73268145387527B067507627A8624D
7827A1604A79268B4A3B7B278B483A7C279450407D279C54437E269D4E40802682383182268939328326782D2984267C2E2B862684322E8826762928
89267C2D2A8A27762C298C27712A278D27742B288F276A24239026792B299226642120932770282694264F18199627471416972746131599274D1718
9A275018199C264213149D27571B1C9E2751191AA026471516A127511B1BA226501A1AA4274E1A19A527461616A726461516A8273E1313A927401314
AB273E1313AD27391011AE26320E0FAF26361011B1264F1E1BB22650211DB326461F1BB5274F251FB6274D231EB8264C2921B9264C2720BB2748241D
BC26522922BE2745221CBF2647211CC027471F1BC226461B19C3264C1E1BC426471B19C627381413C82651251FC82651251FCA264C1F1CCC273F1816
CD27481E1ACE27501F1CD0264B1E1BD126471C19D327481C19D427471C19D626491C1AD727481C1AD926421917DA273F1716DB26391514DD26321211
DE26311111E026301110E127321111E226311111E427321111E527351312E726381514E827361413EA27351312EB27331211EC26331211EE27311111
EF26311111F126311111F226311111F426371413F527341312F727361413F826361413F927381514FB27451B19FC26461C19FE263E1716FF27491E1B
0028823530012885363103288E3B3504288A3B340628903C3507288C3C3509288A3C340A28873B330B288439320C288E3D360E2899423A0F279B433A
1128913E3712288F3D361428AC514515289E50421728994F4019288140351A288A44391B28803E341D28823B331E2875332D20286C2F2921287D342E
22287C342E24287D352F25287F332E2728793B31282888373129289C433A2B288D42382C289A51412E28863E352F287E332E30287E322D3228792F2B
34276724223428662221362883332E3828943F373928993F383A28772D2A3C289A3C363D28A9423C3F27802E2C41289C3C3741289C3C374327A03C38
44289D3B37462885312E472898393549289638344A28AF433E4C289741394D28A64E424E288B3D35502899423A5127A5453D5228B54F455428C26652
5627BD6D555628C96D575928A8604B5A28B2654F5B289D5B475D28A3604B5E289656435F27AF614D6128AA57476228AA5E4B6428AC604C6528A25444
672796443A6828923E3769289D413A6B289D463D6C289E473D6E27873A337028993B3671289E443C7228A1544474289555427528B46D547628A7654E
7728A7674F79289D56457A27914C3D7C288042367D288041357F289D544480289B504182278B3B3483288F493C852892493C86288D41378728933B35
89289037328A28973D378B288D37328D2883312D8E28762B289028752927912860212093286E27259428772B289527581C1C97285018199828481415
9A284F18199B285119199D284915179E28481516A028622221A128682423A328571E1DA4284D1818A528421314A728421314A8283E1213AA283D1112
AB283B1112AD283C1213AE283F1414AF284C1B19B0284B1919B228551F1DB4284C1D1BB5284B1F1CB628552620B828542821B928502620BA28532A22
BC2848211CBD284B261FBF284E2821C02847221CC128481E1BC328471C1AC5283F1715C628441918C7283C1514C9284B1C1ACA28522520CB28451B19
CD28401917CE28481C19D028461B19D1284D1F1CD328401816D428431917D5284A1D1AD7284B1D1BD8284C1E1BDA273F1716DB28381413DD28301110
DE28301110E028311111E128321211E228311111E428351312E628381513E728371413E828321111EA28321111EB28341211EC28321111EE28311111
EF28321111F128351312F228381514F428341312F528331212F628351413F828381514F928431A18FB283E1716FC28471C1AFD284A1E1BFF284D201C
00298C393302298235300329883732042A8636310629923E3707298E3B35092A943E370A29893B340C29873B330D29883B340E2998423A102A903E36
112A9640381329923E37142A8D3D35152A903E361729AF5D4B1829984E401A298341361B298943381D2A803F351E297E39311F2975342D21296E2F2A
2229853C34242A9B453C2529A1483E272AAE5F4C282AA75143292998453B2B29B3634F2C299D55442E29833C332F29934038302A84342F3229642422
342967222235296F27263629CA584C3829BC51473929BA4C443A2A722B283C2ACE594E3D2A983B363F29A13D38402A7E302C41298A3430432988332F
44299A3B364629953934472AA1423B48299B3E384A29A8453E4B29B54F454D29A754454E2AAC59485029914339512A98443A532AB8624F5429A55545
5529A255455729A95A48582A9858455A29A9604C5B2AB874585C299F624B5E2AB0685160299251406129B56952632AB7624F6429A254446529A75545
662A9B51416829994F4069299F4F416B2AA152436C29984E406E29B457496F299B4C3F702AB1624E72299F54447329A55C497529B06A527629B06C53
772AA3604A792A9E59467A2A8D493C7C299B53427E2A9A55447F2A95544280299D58458129A25B48832A9A5443842A9951418629823F35872A964B3E
8929963D368A298737318B298B38328D29943C368F298B3531902984312E91297E2E2B9329591F1E942A742B2895296F282697295D1E1E98295B1C1D
9A29561A1B9B2A571B1B9D2A52191A9F2A682523A02A762C29A129632221A329662523A429461516A529481617A629471516A829411213AA293D1112
AB2A441314AC2A3C1112AE29481818AF2A491818B129501C1BB2295D2120B329551E1DB529531F1DB629401716B8294F211DB92A59221FBB294A1D1A
BC2A4D1E1BBD294C241EBF29502620C029532A22C2294D251FC329461D1AC52A411917C629311110C729471A19C9293F1715CB29461B19CC2A341211
CD293D1514CF29461B18D02A441A18D129461B19D329411817D4293F1716D62A491C1AD729451B19D8294F211DDA29491D1ADC2A481C1ADC29371413
DE29311111E029321211E129311111E229311111E4293A1514E629361413E729321211E829341211EA2A311111EB2A311111EC29311111EE2A331211
F029361413F129391514F229361413F429361413F52A381514F629381413F82A3F1816F929411917FB2A481E1BFC294A1E1BFE294E201DFF2951221E
002B772F2B012A7F342F032B8D3934042B843631062B8A3732072B8D3A34092A943E370A2B8D3B340C2B8539320D2A853A330E2A853A32102B8F3D36
112A964038122A8C3C35142B9C433B152A903E36172B97433A192BAF59491A2B9A4F411B2B944C3E1C2A8540361E2B8240351F2A7C3830212B904339
222B97493D242B904439252BA25645262BB4604D282BA25444292A9F4E412B2B9E53432D2B8E37322D2B8E37322F2AA2433C302A84342F322BA03F39
342B742827352A712A27362B964339372B914038392B9F433B3B2AAC413C3C2BB64D443D2BA9463E3E2BAF4F43402A7E302C412B914339432BAA4C41
442B954038462B8C3A33482B9A423A492AA5483F4A2BA554454B2BC562514D2BB25F4C4F2B965040502B97493D512BA45646522BB3654F542BB1654F
562BB76F55572BBE755A582BA7614C592BB06C535B2BA4694F5D2BB668525E2BBD7459602BAE6C53612BAC6B52632BB96551642B985543652AAD5D4B
662BA5634C682B9E56456A2BA659486B2B9B4D406D2BA44A3F6E2B9A4A3E6F2BA95747702BAE654F722AA85F4B742BAC6A51752B9E5B47762BA4604B
772BA9654E792BA5614B7B2BA55F4A7C2BA95E4B7E2BAB644E7F2B9E5F49802A915542822A944F40832B9B5946852A934B3D862B904D3E882B893F35
882A994F408A2B9E50428C2B8A45398D2B984B3E8E2B8B42378F2B8B3F36912B934037932B8D3531942B80312D962B612421972B7A2C29982A6B2423
9A2B6220209B2A571B1B9C2B4C18189E2B612220A02B712826A12A692423A22B7B2E2AA42B6F2A27A62A6C2725A72B4B1617A82B3B1112AA2B411213
AB2B3D1012AC2B3C1012AE2B401314AF2B3C1112B02B451616B22B441616B32B3E1213B52B3D1213B72A2F1010B82B371312B92B341211BB2B501E1C
BC2B4A1D1ABD2B53211EBF2A4F221DC02B4F241EC12A4B241EC32A431D19C42B48221DC62B3E1816C72B441918C92B2F0F0FCA2B341111CC2B331010
CD2B391413CE2A3D1615D02B501F1CD12B4B1D1BD22B421917D52A461A18D62B3F1816D82B4F1F1CD82B4F1F1CDA2B4B1D1BDC2B4D1F1CDD2B522520
DE2B461C19E02B341212E12B391514E32B371413E42B341312E52B341212E62A331211E82B321111E92B311111EB2B311111EC2A311111EE2B381514
F02B341312F12B331212F22A331211F42B381514F52B451B19F62B431A18F82B4A1E1BF92B4B1E1BFB2B4E201CFC2B50221EFD2B542621FF2A522620
002C742E2A022C762F2B032C6D2C28042C80342F062C81352F072C873631082C903A350A2C8F3C350B2C8F3B350D2C8338310E2C883B340F2C863B33
112C893B34132C954038142C8A3B34152C984139172C903D36182C8E3E36192CAB51451B2D9D4F411C2C954D3F1E2C7C3D331F2C804035202C984C3F
222CA95244242CA15746252DAF6750262C9C5745282CB36550292CBC71582B2CA74D412C2D923B352E2D883E352F2C792F2B302C9A3B36322CA04B3F
332C642523352C95463B362C8D4238382CB25748392C9D433B3A2C8D40373C2CA6473E3D2CA0413A3F2C97473C402CA3463D412CA74D41432CB45D4C
442C9E4C40462CAA4E42482DAB4A40492CB349414A2CCC63524C2CB75C4B4D2CAF5F4C4F2C974F40502CAA5D4A512CA55947532DCB755C542CBA6A53
562CBD7559572CBC7B5C582CB170555A2DB078595C2CA2634C5C2CA2634C5E2CAB654E602CB47759612CA96850632CAE624D642DB16C53652CB37457
672CA8634D682CB3624E692DA257466B2CAC5F4C6C2CAD55476E2CB452466F2CC96B56702CA75847722CAB634E742C985644752DAF6A51762C975644
772CBA6D55792DA15D497A2CAF68507C2C904C3E7D2C9B55447F2CB36D54802CA4664E822C9C5D48832C854A3A852DB07256862C8D5240872C8D5340
892C924D3E8A2D965E488B2C864A3B8D2C9354428F2C974E3F902C924C3E922C8C4439922C8C4439942C863932962D893A33972C83312E992C5D1E1E
9A2C6F23249B2C6420209C2C5018199E2D5D201FA02C6E2825A12C712826A32C6A2624A42C5A1E1EA62C401314A72C481516A82C3E1112A92C451415
AB2C421214AC2D421314AE2C441415AF2C360F10B12C3C1213B22C371011B42C380F11B52D340E0FB62C4C1919B82C501D1BB92C341212BB2C421716
BC2D3E1615BE2C51211DBF2C552621C02D522720C12C48211CC32C502922C42C4E2820C62C4C221DC72C4D1F1CC92C3C1614CA2C260B0CCB2C300E0F
CD2C421816CE2C321111D02C441A18D12C4C1E1BD32C451A18D52C3E1715D62C361312D72C3E1715D82C461B19DA2C451A18DB2C481C1ADD2C4F221E
DE2C50231EE02D3F1816E12C391514E32C331211E42C351312E52C331211E72C311111E82C311111EA2C321111EB2C321211EC2C361413EE2C371413
EF2C351312F12C381413F22C391514F42C451B19F52D491D1AF72D4C1F1CF82C481D1AF92C4D201CFB2C52231FFD2C522721FE2C542621FF2D532922
002D78312C012E77312C032D772F2B042D6C2B27062E6D2C28072E823530082E8B39330A2E8736310C2D8D3A340D2E923E360E2E8D3B340F2D853932
112E8A3C34122D853A32142D8F3E36152E943F38172E8A3C34182E9B423A1A2E8F3E361B2EA64B411C2EA14F421E2D8F463B202E93463B212EA85345
232E965041242D954F40252EA15846272DCF755C272EB65749292E83322E2B2DA7413B2C2E9D453C2D2EA5463E2F2E79302B312DCE5F51322DBF5449
332EBE5549352DA35545362EB05647382DAC4D42392EAE54463B2EBB5A4B3C2EB057483E2DBD604F3E2EBD604F402EB5634F412DA34E41432DAB4F43
452DA9463E452EAE4940472EA7473E492D9F3F394A2DCA5A4D4B2EC65A4D4D2EB55B4B4E2EB95448502EBE5F4E512D995041532EBE6E56542DBC7358
562DAC664F572DCA8463592DC788655A2E9F6C505B2DA76E525D2EA4624C5E2EB571565F2DAD6F54612EA1614B622DAD5F4C642EAA5C4A652EB8614E
672EA95445682DB96A53692DA257466B2DAE5A496D2D9F4B3F6E2EBA57496F2EAC5244712E954B3E722E9F5444742EAC634E752DAF6A51762DA05F4A
782DA457467A2EAD624D7A2DA35F4A7C2E9A57457E2DB869537F2EAB6950802DA6614C822EAC6D53832DB07155852EA46950862D9E654D872EAE7055
882E9D644C8A2EA670548C2D8D5A448D2D85533F8F2E8F5643902EA0614A922E98624A932D975443952E965B46952D7A3930972E864035982D792C29
9A2D51191A9B2E55181A9D2D4914169F2D782B29A02D792C2AA12E913933A32D692523A32E662422A52E5F201FA62D4C1818A82D3E1113AA2E471516
AB2D411113AC2E461415AE2E451415AF2D3A0F11B12E3C1012B22E3B1011B32E340E0FB52D340E0FB62E3B1011B82E401314B92D511D1CBA2E4D1C1A
BC2D3E1615BD2D501E1CBF2E4C1D1BC02E562721C22E48231DC32E512821C42E522C23C62E512620C72E4B231EC92D351212CA2D331010CC2E290C0D
CD2E2A0C0DCE2E2D0D0ED02E421817D12D441918D32E3B1614D42E451A18D62D351211D72D2E0F0FD92D381313DA2E351212DC2D471B19DD2D4F211D
DE2E4D201CE02E491D1AE12E3C1615E32E321111E42E321111E52D341211E72E311111E82D311111E92E341312EB2E391514EC2E341312EE2E361413
F02E391514F12D381514F22D421A18F42D3E1716F52E481D1AF62D4B1F1BF82E52231FF92D50211EFB2D532721FC2D542721FE2E562B23FF2E542A22
002F80352F012F6A2C28032F79312C042F702D29052F752E2A072F6C2B27082F76302B0A2F8436300B2F8435300D2F8D3B350E2F8B3B34102F963F38
112F843932132F873B34142F873B33162F9B423A172F974139182F863A331A2F903E361B2F933F371C2F9C463C1E2FA956461F2FA55545212FB9624F
222FAC5B49232F904B3D252FAD654F272FBA604E282FA1403A292F9439342B2FA3413B2C2F8F3F372E2FAA473F2F2FAD4940312F9D3D37322F933934
332FBB5C4C352FB55146362FA4493F372FAA483F392FA752443A2FA84E423B2FAB4F433E2FC46B553F2FC27259402FCA7A5E422F974F40432F9B473C
442FA0453C462FB44E44472FBA4E45482FBB5C4C4A2FAB4F434B2F9440384D2FAA4E434E2FB25748502FBC6551522FB56A52532FB36851542FBE6D55
552FC97D5F572FE3926E592FD7926C5A2FB97C5C5B2F9B664D5D2FAD68515E2FC3775B5F2FAF6B52602FB56E55622F975342632FAC5D4A652FB7614E
672FB15045682FBC604F6A2FB157486B2F9E4F416C2F8F3F366E2FBC584A6F2FA14D40712FAA5B49722F8C4D3D732FAB5B49752FAB5F4B762FB46751
782FA05C48792FB369527B2FB66C547C2FAE6D537E2FAB6E537F2FA0634C802F925643822FBD7C5D832FBA7E5E842FB87E5D862FB77B5B872FA66B50
892FB173578A2F95624A8C2FA36E528D2F97654B8E2FA5644D902FA66950922FAA6C52922FAA6C52942FA2634C952FA76B51972F914E3E982F7B3C32
9A2F7B2E2A9C2F6721219D2F5B1D1D9E2F7027259F2F712625A12F893C34A22F8D3933A42F7A2C29A62F511819A72F4D1617A82F471516A92F431214
AB2F3B1012AC2F390F11AD2F3E1113AF2F3C1112B02F3C1012B22F3E1113B32F3D1113B52F350E10B62F380F10B82F401414B92F381112BB2F4A1A19
BC2F441817BD2F441917BF2F4A1C1AC02F4C1D1BC12F4D221DC32F49251EC52F4C2820C62F48231DC82F4C201CC92F491C1ACA2F3C1614CC2F2C0E0E
CD2F2C0E0ECF2F2C0D0ED02F301010D22F3C1514D32F391413D42F411816D62F371312D72F310F10D92F391514DA2F321110DC2F3D1615DD2F441A18
DE2F50201DE02F50221EE12F481C1AE32F321111E42F311111E62F321111E72F321211E82F351312E92F391514EB2F361312EC2F361413EE2F381514
EF2F3C1715F12F3F1816F22F471C1AF32F4B1E1BF52F4D1F1CF72F542620F82F542721F92F552721FA2F552621FC2F532922FE2F562923FF2F542721
0030973F380131A1423B03306B2D2804316E2E290630732E2A0730772F2B09306E2C280A316C2B270B3177302C0D308836310E308C3A3410308F3C35
11318E3C3512308D3C3514308B3C351530863A331730933F3819308F3D361A30933F381B30913E371D31A750431E308E493C2031AF55472131A35746
2231A158462430A3634C2531A95E4B2630AA54452830B44A422931A6443C2A31BA584A2C31A94D412E31A24C402F31A54A4031309A3D373231B04E43
3431BD5C4D3531AF51453631BF594B3730AC4D423931C463513A31C568543C31CE785E3D30AF664F3F31C9775C4131C56A554230C06B554331CA6754
4531B546404630AB49404730C05A4C4930A5483F4A31BC55494C31B354474D31A94C414E30C361505031A455455131CC715A5330B268515431A55042
5530C262505731DF80645830E8926F5A31C57C5E5C30985D475C31A5654E5E30AE67505F30B169526130C7755B6230B5604D6430AD5D4B6530BF6652
6730AB54466830AC594869309A4F406B30B857496C30893C346E30BF5D4D6F30B95C4C7030A55C497231A25F4A7330934D3E7530A65A487630B46A52
77309B5D487931A5684F7B309F5D497C31B375587D309C5E487E30A36B518030A569508130A66C518330B97D5D8430AF73568630B4785A8731B67A5B
8930A96D528A31B174578C31AD76578D31B5795A8E308554409030A8695091309F654D9331995A469430A96B5196308E5D469730844E3D9830954E3F
99308841369B30732B289C317D2F2C9E30672121A03086332FA13078342DA2309A4139A4306F2926A531782B29A73151191AA8304E1618AA314C1718
AB314E1718AC31421214AE30411113AF31471516B1303C1112B231411314B430451516B531411314B631360E10B830431515BA30421515BB30461918
BC304A1A19BE30411716BE31351011C1304E1F1CC2304C201CC3314E1F1CC53048261FC6314E251FC7304A231DC9304F221ECB30441A18CC30441918
CD30351211CF31331111D0302A0C0DD131280B0CD2312C0D0DD430331111D531321010D7302E0E0FD930361212DA30300F0FDB312E0F0FDD303E1715
DE313C1615E0304C201CE130471B19E230491D1AE430321111E530321111E730371413E830391514EA30331211EB31381413ED30391514EE30451B19
EF30421A18F1314A1E1BF2314D1F1CF431542520F53052231FF631552721F831522821FA30552A23FB30552A23FC30542922FD31542922FF30562B23
0032752D2A01328E3934033181353005327D332E06326A2C280731702D290932722E2A0A316C2B270C326E2D280C326E2D280F31903A351032893732
11328D3B3412328A3B3414318338321632863A331732893C341832873B331A329D443B1B32AE4C421C329C433B1E32A2423B2032A35A472132B16650
2332B371562432C67F602532AA5F4C273298483C2832A74D412932AD4E432B32963C362C32BA5A4B2E32AD4E432F329840383132B953473232943E37
3432B95D4D3532A54E423632BB5A4B3732BF5F4E3932984B3E3A32C76B563C32B96A533D32C171583F32C168534032BA624F4232B55A4A4331CA6754
44329538344532B547404832B94B434932B855484A32A44A404C32A64F434D329B493D4F32BB65515032B058495132BB65515332A453445432AB5245
5532C261505632C15D4E5932B76D545A32C9795D5B32C0785B5D32AC664F5E32894E3D5F32A65E4A6132A85E4A6232A05B476432AA5F4B6532AB604C
6732B4634F6832A752446A32B34F446B32B14E446D32B753476E31B9584A6F32A95A487132BC765A7232C1755A7332AA6B517532A6684F7632AE6C52
7832AE71557932A56C517B32A66A507C32AA6C527E32B97B5C7F32B175588032AA6D528232B56E558332BB785B8432CC8A678632C280608832A97054
8932B174578B32AC74568B32AC74568D31B5795A8E32BD7E5E9032925F4791329D644C9332975E489432975C479632B173569732B2775999327F4236
9A32863A339B32923F379C329035329E32722A27A032802E2CA132983B36A231833A32A432853932A531782B29A732591C1CA832662422A9325D1F1E
AB324C1618AC32551A1BAE323A1011AF32421214B1324F1919B2324F1919B332501A1AB532360F10B7323F1113B832401113B9323D1012BA32451516
BC323E1414BE32371111BF322D0D0EC0323B1313C132451917C3324B1D1AC432411A17C63249201CC73249221DC9324B231ECA324F241FCC32461E1A
CD324A1D1ACF32421817D0312B0D0DD2322B0D0DD332300F0FD432421817D631341211D7322E0F0FD932341111DA31321010DB323A1413DD31371312
DE32341211DF324C1F1CE1324B1E1BE2324D1E1BE4323C1615E531331212E732361312E932371413EA32381514EB32401917ED323F1816EE32491D1B
F0324D201CF1324F211DF23252231FF432522721F532542621F632522620F832532A22F932552922FB32552822FC32552A23FD31542922FF325C2D26
003498403901336D2B270333983E3804339E403A063383363107348D3B34093377312C0A33712D290B33752E2A0D34772F2B0E3377302C1033823530
113486373113338F3C351433913D3616348F3B351733863A3318338B3C3519338339321B33B54C431D33B349421E33A2453D1F33B2644F2133BC775A
2234AC68502434AD5E4B2533AA53452734C0564A2833B8584A2A33A23E392B33BE594B2C33AF52452D33BE574A2F34AC4D423134A34E413234954239
3333B250443533C35D4E3633B351453833A652443933AA56473A33B159493B33CF735B3D33B266503F33C164514033B3604D4233C35B4D4333B04840
4533A9403B46349F3C384733A53E394934C8594D4A33BC584A4C34B65C4B4D33B468514E339451405033B15B4A5133A954455233BA5E4D54339C473D
5633B05A4A5734C7765B5933AE69515933AE69515B33B56D545C34BB6D555E33B26E545F34C3785C6133C3755A6233C1775B64339D5C476533B6614E
6633AB5E4B68338E413769339A3C376B33B654476C33BB56496E33C65D4F6F33CD6F597134BE74597233B872577433B06C537533B071557634B87559
7833BB7F5E7934B472567B34B36F557C33B069517D33C9795D7F33C27B5D8033AA654E8233AA644E8334A65D4A8433BC75598633C27E5F8734B46F55
8833C07D5E8A34BB70578C33A46E528D33A36D518E349F6C50903398644B91349C674D9333905A459533AC6A519533AC6A519733A0674E99339A5945
9A338543379B337F38319C34853E349E34913C359F337E302CA133802F2CA3347C2F2BA433893C34A53486322EA6346F2926A834622120AA33672422
AB3352191AAC33501919AD344F1718B033471416B1344A1517B2334F1819B434421314B534521A1AB7343C1012B833370F10B9333D1012BB333F1213
BC33320D0FBD33320D0FBF332D0C0EC1332F0E0FC234351010C334391112C4333B1614C6334A221DC7334D231EC934471F1BCA334E231ECC334B211D
CD33491C1ACF33441A18D0333A1514D234280B0CD333321010D433321010D633481B19D833301010D933351211DA33381413DB33361312DD33321111
DE332F0F0FE0334B1D1BE1343F1816E2334B1E1BE4333B1614E5333A1514E734391514E8343A1614EA33451B19EB34481D1AEC33441B19EE344F211D
F03350211DF034532620F234542621F433542621F533522822F634552923F834542822F934552A23FB33562B24FD33562B24FD34542620FF3352241F
0035893B3401358E3D3603358838330435702C290635923B3607348D3B3408347F342F0A3475312C0C3577312C0D35712E290E35752E2A10356C2B27
113577302C13348B3833143587363115348A3B341735903C361935973F381A358E3A341B358E3B341C34AF47401E35C466531F34AA5F4B2134A96850
2234AC68502435BA5D4D2535BE5A4B2635B650452734C0564A29349D3D382B35AB56472C35CA64532D3596453B2F35B456483035BC5F4E3135A85144
3335A94F433535A74B413635B554473735A653443935BD69533A35BA66513C35BC63503D35C164513F34DC755E4035CC594D4134D467564334BB5548
4434C5544A4635BD48424735C14C454935AF4C424A34B450454B35C05B4C4D35AF5A494E34A453445035A65A485235CE68555235CE68555435CC6755
5634BB67525735D87E625935BC71575A34AC6B525B35AF68515D35B56F555E35C071586035C373596134A9624C6235B169516435C56D566535B25F4C
6635B35C4B68349641396935B95D4C6B35A74F426D35A055446E34CA64536F35B0654F7135BA6F567235BB75597334AF6E537535B074577635B8795B
7835B471567934B472567B35BC6F567C35B465507D35C9795D7F35A95E4A8035B2634E8235B366508334A65D4A8534AE6A528635A6674F8735B16951
8935A4604B8A35BD73588C35B87B5C8D35B174578E349F6C509035A67154913591634A9335A6715494359661499635A2604A9735AE71559935894C3C
9A359B4B3F9B359D52439D348A3C349E35A24B409F35964239A1358B3631A2347F302CA4347D2F2CA6357A2D2AA735722927A835672322A934682423
AB345D1E1EAC35481315AE354B1617AF35491617B135551B1BB2354B1718B435451516B534521A1AB634371011B7353F1414B9343B1011BB354F1919
BC35441516BD35431415BF34320E0FC035371011C234351010C3352C0C0DC535351111C6344A1D1AC8354C241EC935532C24CA354C2620CC3549211C
CD344A1E1BCF34441A18D035491C19D1353E1715D2353A1413D535391313D535391313D7353E1615D834431A18DA34451B18DB354B1F1BDD35451A18
DF353D1615DF342F0F0FE135321110E335481C19E4343A1514E5353E1716E735441B19E8343A1614EA343E1816EB35471D1AEC344B1F1BEE35532520
F035552721F135542621F235532922F435542A23F535542721F735562B23F835562B24FA355B2D25FB35552821FC34592A24FE344F241FFF34522620
0036873B33013685393203378439320437913E3706366E2B280736782E2B0936A0423B0A379B3E380B3680352F0C366A2C280E3677302C0F36712D29
1136772F2B12366F2D29143685363115378E39341736893A331936AA4B411A369E413A1B37A94B411D36C0604F1E36C465522036A7624C2137C27359
2237B568512336C56D572537B956492736B2453F2736B2453F2936B655482B36B356482C36B85C4C2E369C493D2F36BD62503136BD614F3237BC5F4E
3336994A3E3536C267533636C05D4D3736B154463936DC735D3A36C86B563C36AE59493E369D453C3F36CB51494036CE4F4842369F443B4336BC5549
4536AF453F4536AF453F4836B853474936BA54484A36CF60514C36D166554D36F076624E36C261505036D0735B5136B6634F5336A14D415436B8584A
5636CD705A5736D1795F5836C072585936AB614C5B36A7614C5D36AF67505E36C97B5E5F37C16E566136B369526336A855466336A855466536B25E4C
6637AB57476836B45D4C6936B9614F6B36A34C406D36DE735D6E36C573596F37BD6B547136BF72587236C8775C7436BF7D5E7536BC7E5E7636BA7358
7836AB6B517936AD69517B36AD614C7C37AD634E7D36B664507F369D57458036B2614E8236AE5C4A8336BD68538536BB64508636A7604B8836AE6851
8936AD664F8B36A4654E8C36BD795B8D36AF6E548F379B664C8F36AE74579136A470539336A470539436AB7255953697604997379E604A9936A6654D
9A36904B3D9B36A853449D36873D349E368B3D359F36933F37A1368A3732A2369A3C37A43684322EA53681322DA736742A28A836612020AA36451415
AB36481315AD36451214AE36511819B037461315B1365E1F1FB2366A2624B4366A2724B5365E2220B736571D1CB736571D1CB936471617BA36491717
BC36511B1ABE36471717BF36441616C0363D1213C236330F10C3363F1414C536491A19C636451A18C83647211CC936512922CA364A271FCC36522A22
CE364E2820CF364C241ED036461D1AD236471B19D3363C1614D4363D1615D537411716D7363C1514D836451A18DA364D211DDC36481C1ADD364C1E1B
DE37441917E0363C1614E136300F0FE336361212E436331211E636461B19E7363A1614E9364B1E1BE9364B1E1BEB364E201DED36532620EE36522721
F036512721F136542A22F236532A22F436542721F537552B23F636562B23F836562B24F936542721FA3652241FFD36522621FE37542C24FF36552E25
00379B433B02389641390338843A320437913E3706388E3D36073777302C08388838320A379B3E380C378B3A340D38963E380F386E2E29103873302B
1137752E2A13376C2B271438772F2B1538702D2916387D312D1838B24E441A3893443A1B38974A3D1D38AB4B411E37B756491F38B76E552137C27359
2238AC614D23389C4D402538AA49402637B34B4228389653422A37C15D4E2A38BA5A4B2C37BE5B4C2D37CA5A4D2F38CA6A563037BE604F3237BC5F4E
3337AF55473537CF64543637C96955383899463C3937CA5C4E3B38C864523C37BA66513D37BF5E4E3E38A3433C4038B34D434137BC574A4337BF4E46
4538C450484638CD5A4E4837B654474938A0423B4A38C04C444B38A8473F4D37D86C594E38AE54465038D1745C5137CF6D5853379E493E5437C86352
5638D9755E5737CA795E5838C070585938BD6D555B38B46A525D38AE604D5E37C56D575F37C16E566137BE70576237B6624E6438B6634F6537B2604D
6638BF64516838AE53456937BA63506B37B156476C38AE5B4A6E37CA725A6F38C7745B7038CB795E7237C3775B7338D085657538D18D697638C07E5E
7838BA74587938CD84637A38995F497C37AD634E7D38B869527F38A259478038AA5F4B8237A153438338A95B4984389E54448637B767518838AE5D4B
8938B15C4B8A37A85F4B8B37AD654F8D38AA674F8F379B664C9038BF7F5F9238AB75569338A16E519438AF77589638AC664F9738AC6C529838AF6A52
9A379458449C38A154449D3790483B9E378E453AA03899473CA1378A3D35A2378D3C35A337873430A538983D37A6388C3531A8385B1D1DAA37622020
AB37481516AC384B1617AE37481315B038632120B037461315B237652322B338682322B5387C322DB7374C1818B8385D211FB9385B1F1EBB38471617
BC374F1A1ABE37491717BE384D1919C038431616C237391112C3373F1414C5373F1515C638541F1DC737481F1BC9384A231DCB384D2921CC374E2821
CD38512821CE374E2921D03847241ED1384A211CD3384E1F1CD537411716D537411716D7384F211DD837431917DA374F231EDB384A1D1ADD38491E1B
DF38491D1AE0373C1615E137331211E237371313E438311010E6373B1514E638341312E8374E221EEA38532620EB37532520EC38552721EE37542621
EF38542A23F137542922F238562A23F338562B24F537552B23F7384F241FF7375A2B24F93750241FFB38542D24FC37552C24FD37582F26FF38532A22
003993403802399C433B0339A2453D04398E3E360639863A3307398E3D360839903D360A398436310B396F2B280D399C3F390E39A0423B10397E342F
11396A2D28123976312C1439752E2A15397B312D1739BA56491839933D361939B155471B39D463541D39BA5E4D1E39C5765B1F39BE74592139B96B54
2339B353462339B353462539A04B3F2739B35F4C2839C0745A2A39C365522B39C762512C39AF50442E39BC614F2F39D8755D3039A45A483239B6614E
3339B35D4B3539BA624F3639AA5A483839B65C4B3939D16F593A39AC54463C39AD57473E39B049403F39AC443E4039C74E474139D6554D4339C64F47
4439AC443E4639D960534839B84D444939983D374A399342394C39AE51454D39A94F434E39A44E414F39D66E5A5139AC56475239B257485439D76656
5539CB61515739E980665839D4785E5939B5644F5B39BD6C555C39BA64505E39BF6F575F39BD6C556139B05C4B6339B5614E6439B85D4C6639B8624F
6739B15C4B6839AE5C4A6939B3604D6B39A45C496D39B76A536D39B76A536F39A25C497139D686667239BF765A7339BC72587539D583647639CD8061
7839BB7A5B7939BB775A7A39BD755A7C39AA5D4A7D39B368517F39B15F4C8039A95F4B8239B3695283399E564585399D53438639B3624E8739B05A49
89399A453B8A399E473D8C39B9604E8D39C16E568E39AE644E9039BD785B9139AE75579339A671549439A0694F9639B46F559739A5654E9839A9654E
9A39AB6F539B399B634B9D39934E3F9E39975342A03999423AA139914239A2399C453CA4399B3C37A539943A35A7395F201FA839571B1BAA395B1A1C
AB39591A1BAD39551C1CAE395A1D1DAF394A1617B1395E1F1FB239531B1BB339632321B539541C1BB739692523B8395D201FB9396C2825BB395C211F
BC395D2220BD395F2321BF39632522C139461616C239541D1CC3394E1B1AC539491A19C6395A221FC839572520C9394C1F1CCA394E241FCC394A211D
CD394D211DCE39431E1AD0394F2720D23948201CD3394A1E1BD4394C1D1BD539471B19D7394D251FD8394F2620DA39461A18DB394F1F1CDD394C1F1C
DE39491E1BE0394C1F1CE1394D1E1BE339371313E439361312E539311010E739411917E839502620E93951241FEB39532621EC39542A23EE39552922
F039542822F139552A23F339552B24F339552B24F53952241FF639512520F839512720F939542C24FB39512922FC39542A23FD39542A23FF39552B24
003AA2463E013AA1463D033A8A3C34053AA1453D063BA5473E073A873B34093B8B3D350A3A963F380B3B8F3D360D3A742C290E3A8A3732103A963F38
113B9F413A133A72302B143B8D3A34153A903C35173A893D35183AB44A421A3B973A351B3BAD47401D3BB8614E1E3AC16D561F3BB67056213AC97159
223BB05B4A243A97433A253BB25C4B273ABB6A53273ABB6A53293ABF6A542B3AB654472C3BBD5C4D2E3BC870592F3BC3765B313BAA5B49323BB45C4B
333BB85F4D353AC57058363ABD6953383AC46351393ABE5D4D3A3ACD5D503C3BB757493D3AA64D413F3BBE5448403BAD4940413AC75148433AD35A4F
443BB05849463BB25648473AD36152493AC35D4E4A3A8C40374C3ABF61504D3AC360504E3AB15A49503AE5725E523BC1584B533BA5483E543BC65148
553ACA5C4E573AD8735D583ABF6C555A3BC468545B3BCC70595D3AB0644F5E3AC26F57603BB7634F613ACE6F59623AB8614F633ABC6451653BB3614E
663ABF6B54683AB05E4B693AB1624E6B3AC0755A6C3BB667516D3BB56A536F3BBB775A703BC0765A723BA15444743BCC7059753BC96E58763BD67D61
783BCD785D793BB664507B3BB25A4A7C3ABC5F4E7D3BB45D4B7F3BB35E4C803BA85847823BB15A4A833AAA5A48843AB3614E863BAE5044873B974239
893BA94B418A3BB856498C3BA54E418D3BAB54468E3BB65C4B903BA95A49923BB36F55933BA2634C943A946149963BA05D49973BA3644D983AAA6B51
9A3BA76F539B3B9360489C3B9F5F4A9E3A9C5544A03B863B33A13A96433AA33B903A34A33A903A34A53AA5413BA63A943934A83A4A1617A93B4E1718
AB3A511919AC3A611E1FAD3B712525AF3A5C1F1EB03A6A2624B23A6C2524B33B672422B53B612020B73B4E1718B73B4E1718B93B551C1CBB3A612221
BC3A6D2A26BE3A612422BF3A602220C13B4E1A1AC23A531C1BC33A551F1DC43A5B2421C63A4F1D1BC73A5E2521C93A53231FCA3A4D221DCC3B461F1B
CD3B491F1BCF3A4B231ED03B4B241ED23A49211CD33A4B211DD43B491C19D63A4E231ED73B4B221DD83B51251FDA3B4A1E1BDB3A481B19DD3A4B1E1B
DE3B441A18DF3A4A201CE13B4B1E1BE33B481D1AE43A351211E53A331211E73A461B19E83B4B1E1BEA3B532B23EB3A532922ED3B542922EE3A552822
EF3B542B23F13A562C24F23B4F241FF33B522620F53A522620F63B572E25F83A562E25F93B582B24FB3A552A23FC3A532A22FE3B532520FF3B4E211D
003C9E453C013CA1463D033BA0453D043CA1463D063C843932073C933F38083CA3463D0A3B8439320B3C893B340D3C8E3D360E3C943E37103C6F2B28
113C7B2F2C123C9C3E39143CA2453D163CB54D44173CBD584B183CA03F39193C772B291B3CB24F441D3C9F54441E3CDB8265203CB56C54213CC27058
223CC76754233BB05949253CC56854273C945241273C945241293BBF63502B3C9A51422C3CAC5A492E3CC66E572F3CC67159313CB45A4A323CC86553
333CBB5F4E353CC76452363CD06856373CB35A4A393CC65F4F3A3CB6594A3C3BB757493D3CC149433F3CB64B43403BAD4940423CC6584C433BD15F51
453BB75C4C463CD4735C473CB35849493CC162504A3CC86E574B3CCB6C574D3CB5604D4E3CB05245503CB34D43513CBF5248523CCF5B4E543CC65249
563CB65A4A573CE47861583CE984685A3BC468545B3CCD6A565C3CD1775D5E3CD57C61603CC86C57613CB5624E633CC46D56643CB56550653CA75C49
673BD2775E683CC9725A6A3CB86D546B3CB3644F6C3CC7795D6E3CC07C5E6F3CB77156713CAC5D4A723CA15545743CC66151753CC66351763CC96452
773CBC6451793CA956467A3CA650437C3CA959487D3CAD5A497F3CB9624F803BA85847813BAC5848833CA74A40843CB34C43863BAE5044873CA4403A
893CAE433D8A3CAD48408C3CB54C438D3C953B368E3CA54B40903CB35C4B913CBD624F923CB46650943B7B4738963CAA5B49973C925743993CB47357
9A3CAE76589B3C8E5B459D3CA5674E9E3B915140A03C96483CA13CA14C40A33C93473BA43C863A32A63C943733A73C702926A83C5B1D1DAA3B581A1B
AB3C561A1BAD3C692121AE3C631F20AF3C5E1E1EB13C591D1DB23C6A2524B43B6A2523B53C692624B63C5B1E1EB73B4E1718B93C501819BA3C531B1B
BC3B612221BD3C5B1E1EBF3C4E1A19C03C581F1EC13C662623C33C662A26C43C75312BC63C5E2421C83C682825C93C632D26CA3C622F27CB3C5E2A24
CD3B491F1BCF3C48211CD03C421E1AD13C552A23D23C48201CD43C4C1F1CD53C491F1BD73C4E201DD93C491F1BDA3C481F1BDC3C4B1E1BDD3C481C19
DE3B441A18E03C4A221DE13C4A231DE23C471D1AE43C461C19E63C4B1E1BE73C4E231EE93C50241FEA3B532B23EB3C573328ED3C542A23EE3C552B24
F03C52241FF13C512520F23C50251FF33C502720F53C532C24F73C582C24F73C582C24FA3B532A22FB3C572923FC3C532621FE3C431B18FF3C421917
003E8F3E36023D9F453C033D9F453C053D9D443B053D9D443B073D9A433A083D8439320A3DA1453D0B3D8E3E360D3D853A330F3D943F38103D893933
113D762F2B133D984139143DB75C4C153E8F3A34173DAC453F183D7129271A3DB649421B3EB55A4A1C3DBC64501E3DB0614D203DAF6750203DAF6750
223DCD6855243DCF6353253DC16653263DB36952283DB76E552A3DCE765C2A3DCE765C2C3DD7765E2D3DD0715A2F3DC67058303EC26E56323DC05E4E
333DB44F45353DC35B4D363DBE5B4C373DBD594B393EB34E443A3EC761513C3DB24A413D3DAB443D3F3DB15245403DC15A4C413DB84F45433DE1705C
443DD3775E453DC87159473DBA5F4D493DC86C564A3DBC624F4B3DCB6B574D3DCC66544E3DB35346503D9F453C513DC7564B533DA0423B543EAC5446
563DD76656573DC16250593EBC604E5A3DCB64535C3DD3725B5D3EDD78605E3DBC69535F3DC66D56613DDA7A61623DD0745C633DDC7F63653DB6594A
663DC56A55683DD47C616A3DC5745A6B3DC3775B6C3DCA7F616D3DCB7B5E6F3DAA654E703DB3604D723DA35042733EBE5248753DB25748763EB35246
783EBD5B4C793EB95C4C7A3D9F50427C3DB7624E7D3DA553447F3DBE6853803EA95345823D9A473C833EA74B40843EA5483E863DA7403B873DB84841
893EA63E398A3DA13C388B3D9E3D388D3DA5433C8E3DA6463E903DBC4F46913DC35F4F933D9F5042943DA04D40963D9C4E40973DA35847983D9A5D48
9A3DAC72559B3E934F3F9D3DB26F559E3E9D624A9F3D8A503FA13D9E5B47A23D944D3EA33E894639A53D913833A63D8D3430A83E672021AA3E55181A
AB3D491516AC3E4D1617AE3D581A1BAF3D5D1C1DB03D5F1D1EB23E54191AB33D652322B53E581B1CB63D6E2826B83D5D1F1FBA3D612120BA3D612120
BC3D501919BE3D501A1ABF3D561D1CC03E642422C23D782F2BC33D6C2A26C53E672925C63D5E2421C73D5C2320C93D632824CA3D682E28CC3D5A2C24
CD3D532922CE3D522822D03D4C251FD13D46201BD23D4C211DD43E471B19D63E4C201CD73D4D201CD93D49231DDA3E4A2921DC3D4C241EDC3D4C241E
DE3E4C1F1CDF3D411816E13E50241FE23D4D251FE43D421817E53D431917E73D4F221EE83D4C201CEA3E51251FEB3E502B23ED3D5B2C25EE3E522620
F03D522620F13D522621F33E522922F33D532D24F53D552B23F73E552922F83D552B23F93D562922FB3D4F231EFC3D441B19FE3D3D1715FF3D3B1615
003E8F3E36013E883B34023F8F3E36043F8D3D36063FA1463D073E9F453C093FA1463D0A3E873A330B3F8D3D360D3FA4463E0E3F9D433B103F8C3D35
113F8A3B34123F933E37143FBE5047153F953834173E742D29183F7026251A3FC6544A1B3FBC56491C3EC0604F1E3EB06650203EBB6E55213FB25447
223EE16F5C243FCA6E58253EA35C49263FC47A5D283EB76952293FD57D612B3FC066522C3EC55E4F2E3FCE7C602F3FB66F55303EC26E56323FAF624D
333FB3594A353EC66050363FD06554373FB95448393FBF5C4D3B3FC8534A3C3ED35F513E3FD75A4F3E3EC65349403FC95B4E423FA6483F433FDF6D5B
443FD56C58453FC96855473FB45B4A493EBE63504A3FC16E574C3FAB59484D3ECC66544E3EBB5B4B503EBC5247513FC3574B523FAE5044543EAC5446
563FAE4F44573FAC5044583FD56B585A3FB156475B3FC662515D3FCD6A565E3FD26C58603FCB6C57613FD0715A623FC26853643FB3654F663EC47158
663FC26B55683FBF6D56693FC97C5F6B3FBB68526D3FCC6D586D3FCC6D586F3FB85D4C713EAA5847723EA84F43743FBA584A753FB6594A763EB35246
773FC86151793FBC604E7B3FC062507C3FAE58487D3FB057487F3EAA5847803FA54C40813FAE5245833EA74B40853EAB463E863E963934883F9F3F39
893FB449418A3FAE433D8C3EAD423D8D3EB749428F3E9F463D903EA74B40913FA65847933E994B3E943E843E34963EA0463D973F9C4F41983FB65F4D
993FC171589C3F9A4F409D3EAB5D4A9E3FA0644C9F3FA56950A13E9C5846A23F9D5E49A43E98483CA53F90463AA73E6D2424A83F581A1BAA3E55181A
AB3E4C1416AD3E501618AD3E501618B03F531819B03F531819B23E54191AB33F541A1AB53F611F1FB63F692323B83E5F201FB93F602020BB3E5D1F1E
BC3F5D1F1EBD3E501919BF3F5B1E1EC03F571E1DC13F6E2826C43F722C28C43F722C28C63F662C26C73E642723C93F70342CCA3F622C26CB3F6C312A
CD3F5C2E26CE3F562E25D03F4F2B22D13F4D2620D33F451C19D43F4A1E1BD63E4C201CD73F4C211DD93F512821DA3F513025DB3E4A261FDD3F512721
DE3F4E221DE03F401716E13F54221FE33F4A1F1BE43F471E1AE53F4B211DE73E441A18E83F4C211DE93F4F2921EB3F512A22ED3F532D24EE3E522620
EF3F552D25F03E562C24F33F532A22F33E522922F53F552A23F63E552B23F83F491E1BFA3F3E1716FB3F3B1615FC3E3D1715FE3F3D1715FF3F461B19
00407B322D01407B332E034080373004408E3D360540873B3407409D443C09409C443B0A409D443B0C40A0453D0D40873B330E40903E361040984139
11408C3D351340B24A4214408634301640B247401740A5413B1840812F2D1A40C553491B40C3584B1C40C55F4F1E40B66B531F40B667512140B25547
2240B05D4B2440D881642540E3916E2740CE745B2840B2614D2940C56F582B40B66B532C40BE6D552E40C782612F40BC71573140D6715B3240C96C57
3340AA58473540BC574A3640CE64533740D65F523940C6574B3A40A43E393C40AE403C3D40AD403C3F40CC594D4041C85A4D4240AB4A414340D46253
4540D1715B4640CC735B4740C066524940C370584A40CA735A4B40C26A544D40BD5B4C4F40BD49435040CC534A5140CF66545340B454475440C05E4E
5541B15D4B5740B658495841B0574859419C4F415B40C764525D40DD715C5E40D365555F40CD68556140D56A576240DE745E6440C16B556540D8735D
6640C766536840E183666940D87A606B40C065516C40C968556D41AD55466F40A855467140AA554672409340387340B955487540C15F4F7640BC5649
7740C25D4E7940C261507A40BA57497C40B658497E40CB6A567F40BD614F8040C868548240B05B4A8340A551438440B555488640B653478840B15145
8940AA4C418A40B757498B40C3604F8D40CA6C578E40D47A5F9040C76E579240CB795E9340BF73599440965C4695409A55449740A35C489840BB6651
9940BC6D559B409551419D40B45E4C9E409C59469F40864639A140AD614CA2409D5745A440925241A5408D473AA740762E2AA84051191AAA40581B1C
AB404C1417AC40541819AE404D1617AF404C1517B04056181AB240571A1BB340511819B540581C1CB6405B1E1EB84082312DBA407C2D2ABA407C2D2A
BC405F2120BD40662422BF40652523C040511A1AC140561D1CC3406A2B27C44075342DC6406D312AC840692F28C840692F28CA41682F28CC406D312A
CD4065342ACE40613228D0404D261FD141552B23D240512A22D4404D1D1BD640491C1AD740471F1BD940502821DA40532C24DC404D2C22DD404B251F
DE40512520E040431817E1403E1715E2404C1D1BE4404F211DE5404E241FE7404F211DE8404C201CE9404F2A22EB40512B23EC40542F25EE40522D24
EF40542A23F140532A22F240592E26F340552B23F54051251FF740431A18F8403F1816FA403B1615FB403A1514FC403D1715FD40451B19FF4051211D
00417C352F01417F352F03417B332E04417A342E05427B332E074280373108428D3D360A41A1463D0C419D443C0D429B433B0F41843A321041984139
1142AB473F12426E2A271442A4463D1541A2473E17418F37331842A6433C1A42AC4E431B42B456481C42C0614F1E42CB795E1F42AF604D2042CB6553
2241E178612442C16D562542D5765E2642C06C552842B964502942D880632A41BD72582C42E898722E41F2A1782F42D882643142D06F593242CF6C58
3441C75F503541C254493641C14E463841C250473941B44B423B41A43C383C429B38353D42B3443F3F42C6564B4042C752494241C154494341D26052
4441EB6F5E4641D0735B4741C66F584942BF6E564A42BF6D554C41D169564D41DA67574F42CC5B4E4F41D5584E5141C767545341BA5F4D5442C76C56
5541B15D4B5742B159495842D66D595A419B4D3F5B41B45A4A5D41E367585E42CB5B4E6041DA5D516142CA5D4F6242C862516342C8594D6542B75347
6642C563516842BA584A6942AC4F436B41C560506C42C664526E42AF5F4C6F42C067537141A44E4172419E493E7342A84F437442A74A407642C35047
7742CB554B7941BD584B7A42C35C4D7C41CE69567E41C766537F42BF62508042AD5B498241AA53458342AA4B408442B8524786429C40398842A4433C
8942AC48408A42AD463E8B41B752468D42B354478E42B155479041B765509141BF70579242B5634F9441AB664F95419E5A4797418947399941B2634E
9A42AA624C9B419657449C429E55449E41AD5848A041A04D40A1419E5042A242A04D41A4429E5444A642924A3DA74196473CA8417F2F2CA941632020
AB41501718AC41481315AE425C1C1DAF42652121B0426E2524B2416F2625B342893530B541662121B6426B2423B8427E302CBA4182352FBB42893531
BC417A2E2BBE42672422BF42772D2AC041702927C24175332CC34171352DC44272352DC642773D32C841662925C9416C2D28CA426B3029CC4267342B
CD41683A2ECF415F3329D041582A23D2414F2921D3424F221ED442582621D64251251FD74149211CD84248231DDA41502C23DB424D2720DD41542922
DE41502620E0424D231EE1423B1514E341431A18E4414A1F1BE542512821E741502821E8424E251FEA41513025EB4255372AED41563227EE41553227
EF42593429F141562B24F241562922F4414D201CF541431A18F7423B1614F8413B1615F942451B19FB41451B19FC414A1D1BFD4150211DFF42471C1A
00439B3E3901439C3F390243913C3604437D352F05437E352F07437B332E09438137310A438E3D360B43863A330D439C443C0F439C443C1043AC4A41
11438D393312438D37321443BC4E451543993D371743A5483E1843AC49401943AB51441B43C25C4D1D43C370581E43C070571F43C86A552043C96452
2243DA755E2443A9614C2543C472592743B568512843CA785D2943CA82622B43A46E522D43C17F5F2D43C17F5F2F43CC785D3043D4785F3243C0604F
3343CB61513543BC584A3643B152453843C350473943A83E3A3A439F3A373C43A33A373D43B646403E43AE423D4043C650484143C553494343E76B5B
4543F4866B4643D3765D4743BD6A544943BC6A544A43C76E574B43BE62504D43B846404F43C8564B5043E277605143C970595343C868545443B45F4D
5543DB6F5B5743AB57475843C967545A43BF5E4E5B43C65F4F5C43BF5B4C5E43CC564C5F43CF594E6143BE56496243CB5A4E6443CD63526543C15F4F
6643C2604F6843B953476943B651466B43BB63506C43CF715A6E43DE7C626F43C669557043D46F5A7243BA574A7443B24C427543AE4A417643A8433C
7843BA53477943B354477B43C155497C43BA57497D43AF56477E43AF524580439E4C408243A2493F8343A6493F8443B44C438643A64C408743AD4C42
88439E413A8B43BB47428C43B44B428D43B747418E43BA4E459043BF584B9143BC5D4D9343A659479443AF5C4A9643BA6B549743AB644E9943D0795E
9A43A45F4A9B43AC604C9D43A8483F9E43AD52459F439D473DA143AD4E43A243AB5244A443A45947A543A15545A743913D36A84383322EA9437B2E2B
AB43682222AD4353191AAD4353191AAF43591C1CB143752827B2437C2D2AB3438F3B34B543943B35B643672322B8438F4138B943823831BA437B2F2B
BC4385322EBE43722A27BF43692523C1437D302CC243803F34C34376372EC44376392FC643723E31C84373372EC9436B2F29CA436D312ACC43643028
CE436C3B2FCF435E3329D043613229D243572721D3434E221ED4434C201CD64349231DD743562A23D843572B24DA434D2A21DB434E2C23DD434B2B22
DE4344211CE0434E2620E143481D1AE3433A1514E4434B201CE6434F2A22E743532E24E843502A22EA43513226EB4356372AED43502E24EE43503025
EF43542F25F143431A18F243411917F3433D1715F5433B1615F6433D1715F8434A1D1BF94350211DFB434C1F1CFC434D1F1CFE43461C19FF43451C19
0045883A3301458E3D3603449C3F3905447C352F05447C352F07447D352F08447A322D0A457A322D0B448138310D44863B330E449C433B104478312C
1144772A291345AC473F1444A9423C1544C45D4E1744B754481844AD52451A45BB5D4D1B44C362501D44BE65511E44C56F582044EC75612144F1856A
2244D16E592345D17C602545C272582645DE82652845D785662A44C687642A44C687642C44CD85642D44C2785C2F44C372593145BA634F3245BE6250
3344C3564B3544D262533644C7564B3844BD46413944BD47423A44B6453F3C449E3A363D45A33D393F45A63E394044BF4B444244D95B504344CF6252
4444D16E594545D56C584745E087684945CE7B5F4A44AB5A484B45A84B404D45CF61524F44CE5F505044DF745E5144F483695345BE63505445C96955
5544B755485744D367565844BB5E4D5944CF5C4F5B45B2443E5D45B550455E45AD54465F45A551436145AF51446244B94F456445BB4F466545C66050
6644AE49406844B3594A6A44CB69556B45CD67546C44CE6C586E45BF5E4E6F45AA55467044CF655472449E463C7444BC55497545B44E447644AE4F43
7845CD5C4F7A45BC54487B45D567567C44B655487D44B75A4A7F44C96C578045C65A4D82459C463C8344AB4B418444AE51448645A6473E8844A2423B
8945A9413B8A449035328B459F3C378D45AA4C418F45B14D439044B14D439144D7705B9344AC5D4A9444B667519645AE5A499744A3594798459E5042
9945B05B4A9C449A40399C449A40399E44B15145A045A84C41A145C05F4FA245AF5C4AA444A05444A5449F5645A744914138A844752A27AA44712625
AB44832E2CAC44822D2CAE455E1E1EB045692322B045692322B245652020B344732927B5458E3632B7447E2E2BB844923D36B9448F4C3DBB447C302C
BC44853831BD447F312DBF45732B28C144803830C244804236C3447E4034C544743E32C644733C31C744753C31C945763E32CB45713D31CB446C352C
CD446A3A2ECF44693B2FD044582D25D1455A2B24D344582520D444481D1AD644532922D7444F241FD845512921DA444D2620DB45522B23DD45492F24
DE444E2A21E044552520E1444E211DE344461C19E3453F1716E5444D201DE7444F2C23E844512B22EA44512C23EB44563227EC44553428EE44563629
EF44542F25F1453F1816F2453D1716F4443D1715F54550201DF74450211DF8444B1E1BF9444C1F1CFB45461C19FC45471C1AFD454C1F1CFF444B1E1B
004695403802458A393303468D3C3504468A393306469B3F3907457D352F09467E36300A467F36300B467D342F0D467B332E0E469E423B1046822F2D
11468B35311246A3423B1446A6483F1646BF594C1746AB4C411846BB53481A46C864531B46D6765E1C46C86B561E46B555482045EB6E5D2146E2755F
2245E179612446D0785E2546BF6F572646DB83662846ED9D752946CA89662B45C283612C46CB7E602D46C5735A2F46D16D583146C865533246C55C4E
3346B254473546B0453E36469D3A363746A23A373946A63D393A46D4514B3B46A03C383D46BB46413F46B4443F4046B2443E4146BB4B434345DB5E52
4446E4705D4646DD7E634746E28A6A4946B871574A46BA5C4C4B46B353464D46C85E4F4E46E9705E5046DB68585146EC78625346CC66545446CE6755
5646E7735F5746EE81675846B056485A46B74E445C46B855485D46BE5C4D5E46AA56465F45A551436146BB56496246C350476446B156476646C36A55
6746A04E416846AB4F436946A64F426B46BB604E6D469F53436E46B7594A6F46CE6F597146AE55477246BA5D4D7346B65B4B7546A8493F7646B85347
7746B952477946C750487B46C7584C7C46D35C507E45C05F4E7F46B34D438045C65A4D8246AD49408345A0483D8446B74C438646A7433C87469F3C38
8946AF453F8A459B3A368B46B648418D46B450458F46AB4F439046B9594A9146C669559245BB5E4D9446A050429646B85D4C9745A553449846AD5144
9A46A14C409B4695433A9C469A443B9E45A3483EA045A84C41A1469F3E39A3469A4D3FA445B36952A546A25143A7469B5041A8469F493EA9469F4D40
AB46812F2CAC46832F2DAE46561A1BB0465D1D1EB1465F1F1FB2466B2423B4466F2625B54684322EB646893430B746893430B94687332FBB46934F3F
BC46804135BE46883530BF46752B28C145722C28C24680312DC3467E352FC4458D4D3EC646814638C746824739C9467C4034CB46793F33CB46793F33
CD46844A3ACF46754033D04562342AD1455A2B24D3465E2B25D445562822D646502D23D7464B2820D846562F26DA46532B23DB465A3026DD46543227
DE464C2921E0464C241EE145501F1CE2464D1E1BE4463A1413E546491C1AE746583428E84657372AE9464B2B22EB464E2C23ED46502B23EE46503025
F046552A23F146512721F34650201DF34650201DF5464C1F1CF746451C19F846431A18F946461C19FA46471D1AFC46451C19FD463E1816FF46411917
0047A5473F0147A1453D03478B3B3405478B3B3505478B3B3507478A383309479B3F390A48973D370B478036300D478136300E47AD48401047722927
11477C2D2B1247BC4A4314479E443B1547D4615316479841391847C35C4D1A47C460501B47BD614F1C48BB56491E47C3574B1F48B049412148BE4D45
2247DE6E5B2447C86D572547B664502748DB81642847DA926D2947F2A57A2B47C67D5F2C48AC58482E48C766532F48C86D573148C165523247AE5446
3447BF524835479E3C37364793353238478E33303948A53E393B47B7443F3C48C049433D489C39363E47C149434047AE443E4147C6554A4347D46353
4547ED876A4647C3755A4747C570584948CA6A564A47C364524B47A14E414D47AD4D424E47E26E5B5048D968575148C25B4C5348C7574C5447C36050
5548D36A575747C65D4E5848B652465947CB554B5B47C6584C5D47C466535E47D3705A6047AB50436047AB50436247C75D4E6447C570586547C97159
6747C762516847BE5C4D6947C45B4D6B47C163516D47BA64506D47BA64506F48BE66527047AE5C4A7248B057487448AB49407547AF4A417648AF4B42
7847B448417947AD443D7B47BA4E457C48B853477E47AD4F437F47A54A408048B454478247A5453D83479B3C378548BE50478647A33F398748B74F45
8947B0443E8A479538348C47B74E448D479D3F398E47AE4C429048BB57499148AB55469247B9604E9447C55F4F9648AB48409747BB54489847B14F44
9A47AF59499B4795483C9D48A6493F9F47A7483FA047A4463DA148B75E4DA248B35F4DA447B65E4DA548A75A48A647913A34A847954239AA47983E37
AB48A85244AC478A3330AE477A2A28AF47631F20B1476D2524B247732626B4476A2423B5476A2624B7478A3631B8478F3732B947913B35BB489D3E38
BC478F453ABD47884739BF476F2926C048772D29C2475D1F1EC347782D2AC5477D3E33C6487B3830C747863F35C9487D372FCA477A3E33CB47763D32
CD48703B30CF47713E31D048744536D247603128D34765332AD44764372CD647502C23D7474E2B22D947543026DA474B2A21DC484D2921DD47513126
DF47563026DF47563026E147471F1BE247461E1AE447371212E6474A1D1BE747573227E947553327EA484B2921EB48552D24EC474E2B22EE474F2B22
F0474E2821F147512721F2474C1F1CF4474C1E1CF548461C19F647421A18F847481D1AF948401917FB473E1816FC473E1816FE47471D1AFF474A1E1B
00499A423A0249A948400349AE4A4204489A423A06499D433B0748893A3409498739330A498C3B340B498A38330D49C053490E48A3423C1048642523
11497E302C1349A53F3A14499639351548B750461748BF574A1949BF5A4C1949BF5A4C1B48C55D4E1D49BB56491E48AE51451F49B24C432149BB5448
2249B056472449D8735D2548AB55462649C76C562748DB81642949DA84662A48E698722C49AF5E4B2D49B65D4C2F48C86D573049E2745F3249B64942
3349C24A443449B3423D3648842B2B3849B946413948A53E393A48BC47423C49B747413D489C39363F49BB584A4049D869584148B251454348BE564A
4549F68D6F4649D8785F4849C06E564849C06E564A49BF55494C48BC5F4E4D48B256484E49B8584A5049CC62525148C25B4C5348C7574C5449CA6352
5648E46A5A5748C35A4D5849CD5B4E5A48C75C4E5B49BB50465D49C669545E48D36E596048C05D4D6149CA69556249C55C4E6449DF82656549D2775D
6749C568546849D16F5A6949CC68556B49C563516C49DE755E6E49C768546F49C45D4E7149CA594D7249BC4C447449B0473F7549B048407648AF4B42
7749AD48407948B448417B49BC4E457C48B853477D49BE594B7E48AA4E438049AA49408248B053468349AA443D8448AA483F8648A8433C8749A2403A
8949A9413B8A48AD473F8B48A5463D8D49A9433D8E49D1554C9049B153469149C35D4E9349B054469449BD5A4C9648AB48409748B351459848BA5B4B
9A48B85C4C9B49B358499D49B453469F49B05245A049B25F4CA149BE6953A349B45E4CA449A9614CA649AD5F4CA749A95847A84996483CAA489C4D40
AB499C4D3FAC489D3F39AE48752726AF48712524B1495A1B1CB249692322B348712525B549782A28B749893430B848913C35BA498F3833BB49903A34
BC4995443ABD49813630BF4879372FC048772D29C2484C1517C3485C1F1EC44882322EC64976322CC84977302BC9487D372FCA49803D33CC48783D32
CD48703B30CF49693A2ED049864B3BD1486F4233D3495E3329D4495D3228D54864392DD74960362AD849522C23DA48523126DC49512E24DC49512E24
DE494D2F24E049532E24E14948221CE24950221EE4483B1614E6493D1515E7484F2922E949583428EA49563227EB494D2921EC49542D24EE4953241F
F049543327F1484C241EF24950221EF348451C19F549471D1AF749401917F8493E1816F949471C19FB49471D1AFC48491D1AFE48481D1AFF494D1F1C
004A954039014A903E37034A9D433B044AA4463E064AA5473F074AA5473E094BA5473F0A4A8B3B340C4A9841390D4AA4433C0F4AA3413B104A7D2F2C
114AAA463E124AB04740144AAC413C154AAE4940174ACE5D4F194AC2574B194AC2574B1B4AB353461D4ABD51471E4AC65B4D1F4ACC5C4F214AC06250
224AE18467244AE6745F254AF3896C274AE18969284AD67E622A4AC16A542B4AB1614D2C4AB864502E4AD3735C2F4AC05D4D304AC15147324AAE423D
334AC24843354A9E3C37364AB84741384AD15049394AD04E483B4AC249443C4ACD4F483D4ABF4D453E4AD15C4F404ABA5247414AC6584C434AD36353
454AF2896C464AE07E63474ACC6F59494ADF69584A4ACF68554B4ACA69554D4AC85F504F4ABC5B4C504ABC5A4B514AD46856534ACC6855544ACA5F50
564ABE574A574AA84C41584AC5594C5A4AA3483E5B4AC653495D4ACD68555E4ACB6B565F4AC56150614ACC5E50624AC95E4F644AD06453654AC86854
674AD96D5A684AD46D59694AC25F4F6B4AD266556C4ACA65536E4AC45A4C6F4ACE5C4F714AC95B4E724AC7554B744AD0564C754AC15349764AB0443E
784AB44740794AB1473F7B4ABF53487C4AAA483F7E4AA64C407E4AA64C40814AB54D43814AB54D43834AAE443E844AAB433D864AB3453F884AAF433D
894AB446408A4AAD463F8B4AAA443D8D4AB847418E4ABB4741904AA9473F914AB1453F924AB14840944AB05848964AA9483F974AA7473E994A9E4E41
9A4A9B52429C4AA54F429D4AB652469E4AB153469F4AB6594AA14AB05547A24AA44F42A44BBC6A54A54AA45947A74AAA624DA84A944A3DAA4AA04A3F
AB4A99463CAC4A9E413AAE4A772927B04A631E1FB14A56191AB24A672221B44A722726B54A792C29B64A8C3430B84A82312DBA4A883A33BB4A8A3C34
BC4A8D4037BD4A8B3E36BF4A884237C04A8C4C3DC14A8A4137C34A6A2423C44A5B1E1DC64A80362FC74A712B27C94A75342DCB4A7B3E33CB4A7B3E33
CD4A733A2FCF4A7C4335D04A6C372DD14A703C30D34A5B3228D44A68362CD54A5F3228D74A643129D94A512821DA4A4D2620DC4A4D2C22DD4A573428
DF4A4F2C23DF4A4F2C23E14A532821E24A491E1BE44A53231FE54A401816E74A4D241EE94A532C23E94A532C23EB4A4D2820ED4A532D24EE4A532621
EF4A522821F14A522821F24A512921F34A471C1AF54A401917F74A471C1AF84A4B1E1BF94A481D1AFA4A471D1AFC4A4B1F1BFD4A4F201DFF4A4B1F1C
004BB04B42024B9B433B024B9B433B044B8F3E37054C923F37074BAE4A41084C9B433B0A4BA1453D0B4B99423A0D4C83312E0F4C9F3C380F4C9F3C38
114CB24B42134B933633144CC65048164CD56354174BCE5F51184CC053481A4BAD4F431B4BAB4E431D4CB84F451E4CB557491F4BBB624F214BDB735D
234CB75D4C244CCC6855254CDE7F64274BB36851284BDF7A61294BEE7D652B4BE381662D4CC65F502D4BCF66552F4CC35B4D304CE66F5C324BB74640
334CB74B43354BCF5A4E364CBA4641374BC24A44394BAB403B3B4CCA4C463C4BB5453F3E4BB951463F4BCC6654404CA34E41424BDC6255434CD36052
444BFD7B66454BFF8B6F474BCE6E58484BCA64534A4CEB7B644C4CC25D4E4D4BD66B584E4BD96C59504BC85F50514BE06D5B534BD66153544CD56957
554BD66052574BBA5347584CC6594C5A4CC7584C5B4BB54C435D4BE576605E4BDA6F5B604CBA4F45614CC04B44624BBE594B644CCB584D654CCF6152
674CD15F51684CC36251694BB8594A6B4BAF4F446C4BB14F446E4BBA4C446F4CBE5549704BC6574B724BB84D44734BB64841754BC04E46774CB35246
784CAD4C42794BB951467B4BC5564B7C4CCB5E4F7E4CC8574C7F4CC8544A804CD95F52824BAE463F834CB74B43854BB64741864BBE4B44874CC7574B
884CB64E448A4BBA4B438C4CAD433D8D4C9035328F4BC84D47904BAC413C914CCF5B4F934BB04A41944CA95345954CC26351974BA5493F994CAA4F43
9A4B9A463C9C4BA74A409D4BA6463D9E4C994038A04BB64A42A14CB84A43A24BB05044A44CB75C4BA54BA15444A74BB0604DA84CB05D4BAA4C9A4A3E
AB4C883F35AC4C954239AE4B8A3430AF4B8A332FB14C7B2A29B24B672121B34B672322B54C702725B64C86312EB84C7F302CB94C8D3631BA4B954038
BC4B91473BBD4C933E37BF4B883C34C14B8E4A3CC14C8A4438C34B7E302CC54B692624C64B772E2AC74C702A27C94B80322ECA4B893F36CC4B793C32
CE4B794435CF4C814B3AD04B713D31D24B763F33D34C784134D54B613229D54C643229D74B642D27D94B562621DA4B4B241EDC4C552D24DC4C552D24
DF4C583328E04B502922E14C49261FE34B441B18E44B501F1CE54B54211EE64C4D1D1BE84C4B261FE94B522D24EB4C523427ED4B4F2F24EE4C4A2B22
EF4C502B22F14B502A22F24B512620F44C461C1AF54B471C1AF64C4A1E1BF84B481D1AFA4C4A1F1BFB4B4C1F1CFC4C4D211DFE4C532520FF4C50241F
004DA1443D024DA5453E034DAF4A41044DB34C43064DAB4840074D974139094D923F380A4D9D443C0B4D913D360D4D9B3D380E4D8E36320F4DBD4B44
114D9A3B37124D732726144DD85B50164DB85A4B174DC25248184DC9584D194DCE5E501B4DAB48401C4DC45A4C1E4DC872591F4DC9775C214DA54D41
224DCE6554234DE07860254DF2896C274DE17D63284DC16853294DB458492A4DC85D4F2C4DDC60532E4DE56A5A2F4DDB6556304DCF5F51324DBB4F46
344DB34C43354DBC4842364DB5443F384DA33E39394DC24A443A4DC749443C4DE960553D4DCA63523F4DCB7059404DDC7F63414DB85A4A434DD75D51
454DC56452464DD76F5A484DAD5044494DB35A4A4A4DC969554B4DD166554C4DC65D4E4F4DC36351504DBD5E4D514DD16655534DD7715B544DD8715B
564DD16D58574DC26150584DCE6453594DD0594E5B4DB4453F5C4DC44C455E4DAD443E604DC05549614D9F3D38624DB3433E644DB54A42664DD55B50
674DD56153684DDF6E5B6A4DC3594C6B4DC8534A6C4DCA544A6D4DBA49426F4DD25E51714DA8453D724D953934734DAC423C754DCB534A764DBA5146
784DAE4D42794DAD463F7B4DCF584D7C4DAE453E7D4DA73F3A7E4DCA4D47814DBC5348824DB54B43834DC55A4D844DCA564B864DB04A41874DB65045
894DB0423D8A4DC64D468C4DB5443F8D4D9636338F4DD1524A904DB84B43924DBE5F4E934DAD5A49944DB3614D964DBE6551974DB6594A994DA84C41
9A4D943B359C4DBA55489D4D9542399E4D933D36A04DBB4942A14DBF5348A34DB75548A44DC4574BA54DB75347A74DA45746A84DA85847AA4DA35947
AB4D984B3EAC4DAB5144AE4D903C35AF4D923934B14D752927B24D852E2CB34C7D2C2AB54D742827B74D86322EB84D7B2E2BBA4D8C3531BB4DA13E39
BC4D993C36BE4D903E36BF4D8B3A33C04D92463AC14D8C4639C34D8C4137C54D722927C64D632321C74D782C29C94D7C302CCA4D75322CCC4D844638
CD4D7A4537CE4C844B3BD04D7A4235D14D7F4B3AD34D6A392ED44D763E32D64D5E2D26D74D572722D84D572520DA4D5B2C25DB4D48221DDD4D593127
DE4D4F2B22E04D502C23E14D45271FE24D4E251FE44D4E221EE64D491D1AE74D411716E84D49241EEA4D4E2B22EB4D513025ED4D522F25EE4D503126
EF4D512E24F14D522E24F24D532B23F44D4A1E1BF54D4A1E1BF64D4E201DF84D4D201CF94D4C211DFB4D532520FC4D4E231EFD4D4E241FFF4D522620
004E8F3D36014E9E433B034EA1443C044EA2443C054FA1443D074EB34C43084EAA48400A4E9440380B4F9C423A0D4F9B3C370E4FA5403B104EC44F47
114E923532134EAD433D144EDE5D52154FC5564B174EC04D45184FBC5A4B1A4FCD6D581B4EBD594B1C4EDB715C1E4EE080641F4EC9795E204FCD6051
224ED15E51234ED36555254EF57F67264ECA6C57284EB7624F294FC75B4E2A4EC75C4E2C4ECF5C4F2E4EC951492F4ED75F52304FC94C46324ED4594E
334EBA4741354ECF544B364EBA4641374FB2453F394FA43E393A4EAE413C3C4EEF60563E4FDD5C523F4EE36C5B404EEA6F5D424EE65A51434FBF5D4E
444EF67B65464ED46C58474EC45D4E494EEB7E654A4EE2765F4B4FD3594E4D4FD763544E4EE57560504ED46655524EE3745F534FB24740544FB2443E
564FEE6358574ED06755594FA53D395A4ED75B505C4FB552465C4EBC53485E4EC9574C604EBA5146614FB34E44624EA6423C644ECA5A4D654FA5443C
674ED1594E684ECA5E50694ECB64536B4EC25D4E6C4FBD5A4C6E4FCB63536F4EB75347704EC55A4D724EB54C43734FC66452744EAC4B41764EEA6F5D
774ED86B58794EAC51447A4FA654457C4EC0594B7D4EC5594C7F4FA84B40804ECA574C814ECF5E51834EAD4C42844FB55749864FCB6754874FC46050
894EA9463E8A4FAC49408C4FAE413C8D4EB4433E8E4EA43D39904EC5564B914FBD6853934FD57E62944EA9634D954FCD775D974FB35547984FBC584A
994FA64C419B4FB651469D4FAD50449E4E923E369F4F9F3F39A14EC9594DA34FB14C42A34EA6493FA64EC35B4DA74EB05848A84EA95646A94EBB6853
AB4FA35D49AC4E964138AE4E94483CB04E933E37B14F822F2DB24E742826B44E7E2B2AB54E7B2C2AB74E87332FB74F8E3732BA4E87342FBB4EA0413A
BC4E9C3E38BD4F953C36BF4E873A32C04E8A3B33C14F7B352EC34E883B33C54E80302CC64E742B28C84E762B28C94E833530CB4F793C32CC4E7C4536
CD4E784335CF4E814839D04E774234D14E7B4436D34F6C392ED54E5F2F27D64E6A3029D74E72382FD84E5E2622DA4E582923DB4F5D2B25DD4F4A201C
DE4F532520E04E552B23E14E542F25E24F592B24E44F4E221EE54E501F1CE74E461B19E84E4F231EE94E522D24EB4E532D24EC4F563126EE4F553227
EF4E523126F14E522D24F24E512922F34E522A22F54E4E201DF64F532520F84E522520F94E532520FB4E50251FFC4E542822FD4F552822FF4E512620
00509A433B01508C3E3603508C3D350450943F38064FA1443C0750A3453D0950A4453D0A4FA3453D0C50933B360D50B246400E50B546401050923633
11507C292912509A37351450DC62551550BB53481750CF6454184FBC5A4B1A50EC7A631B50CF6B571D4FD96C591E50D0755D1F50B25E4C214FAE463F
2250C155492450CB64532550BD65512750D16F592850C166522950BF5B4C2B4FC95C4E2C50BA53472E50BB50462F50BD4E453150DA574F3250E35850
3350AB3B393450CD4E483650BB51463850C048433950C349443A50BE49433C50B2423E3E50CA4D473F50D04E494050D5584E4150C44F474350CE584D
4450CE63534550CB5A4E4750EF77624850D66F5A4A50D861534B50C74F474D50D2514A4E50CC524A5050BF47425250F35B545350D34F495450722726
55509638345750E368585850AB49405A50EF6A5C5B50CB5D4F5D50C4544A5E50E05A51604FCA63526150DA62546250CB584D6450B751466650DB6053
6750CC51496850EF6A5B6A50E56C5B6B50DF68586C50D669576E50CC65536F50D46D587050B9614E7250BE6451744FD06D587550D26B587650CB6F59
7750CF6F597950CC6E587A50BC5F4E7C4FA955467E50B150447F50BE564A8050B651458250C25E4E8350B8604E844FB557498650B8614E874FC46050
8850C267538A508A42378B50AD49408D50AE4C428E50B350459050C969559150CF755C9350CB735A9450AB634E9550B765509750B05245994FA64C41
9A509041389C50BB614F9C50BB614F9E50A1443CA04F993935A150983F38A2509F4039A450AD5144A650A7453DA750B25849A850AA5847A9509D5846
AB50A55B48AC50A25947AE509F5243AF509E4E40B150963D36B250712525B44F752726B55088302EB65086302EB750732827B950802F2CBB4F913A34
BC508E3632BD508D3531BF509B3D37C050873832C24F853831C350913B35C45094433AC650772C29C850712926C9507F342ECA50863F35CC4F884B3C
CD50824F3DCF507C3D32D05077382FD250854337D3507B3E33D45070352DD64F682E28D75077382FD94F5F2924DA50572822DB505E2B25DD504F231E
DE4F532520E0504B221DE150582A23E24F592B24E4504B1D1AE550491D1AE7504C1E1BE84F4F201DEA504B261FEB4F4D2720EC50522B23EE50532D24
EF50502C23F150522922F2504D2821F450512821F54F51231FF750542821F850542821F950522721FA50522721FC50552621FE50572521FF50562520
00519B443C0251A6483F03519441390451883C3405518239320751923E370851953F380A51B757490B52B649420D51AB433D0E51A23E391051973433
11517F2A2A1251A03C381452CB63531551D16A571752EC876A1851D67D621951DA715C1B51CB5D4F1D51FA8D6F1E51E77B631F51CF735B2151D45E51
2251C15C4D2451DD6B592551CE5D502651D86B582851BB5B4C2951D26B572B51D0594E2C51D05E502D51F37A642F51B84B433051DA5E523252ED5F55
3351D24F493551D160513751AA403B3751AA403B3951AC3D3A3B51A23C383C51AF403C3E51BA46413F51B8443F4051BC4A434251C44F474352F67562
4451A94F434551B64D444751CE66544951BB52474A51B846414B51EB5A524D51C64B454E51C34A445052BB46415151BE47425351CF4E485451F05D55
5552E059505751CB5D4F5851A750435A51D163535B51D361525D51AC48405E51CA554B5F51C862516152C65D4E6351BD574A6351BD574A6551C15047
6751D6564D6851EB61566951EA65586B51C65E4F6C52DC6E5B6E51CB69566F51CA6E587052D2705A7251C86F587351BA67527551CA65537651B4604D
7751B45F4D7951CA66537B51BD5C4C7C51C161507D51DB705C7E52CF6C588051AE57488251CF66548351BE64518451BD5F4E8652CC6A568851C36451
8951C76B568A51BB5E4D8C51C860508D51C863528E51AF57489052D2705A9251B15F4C9351B967529452B2634E9652AF5F4C9751B95B4B9851BF5046
9951B656489C51B6604E9D51AC51449E519F4A3F9F51AC4B41A152B14840A351AE4840A451B25045A551BC5549A752A95144A851AE5B4AAA51A35D49
AB51B1634EAC51B0624EAE518C473AAF51A14F41B151983D37B252983935B351832F2CB551923532B6517B2C2AB85182302DB952722826BB51903732
BC518A3631BD5188332FBE5187332FC1528B4237C251863630C351943C36C5518B3732C651732A27C8527F312DC9518F3A34CA518A4438CC518A4D3D
CD51844F3DCF517A3F33D051823F35D15170342CD35175372FD451753A30D551773C31D8516E372ED951623229DA515B2923DC5153241FDD514D201C
DE514A1C1AE05150231FE1514A1E1BE3514D1F1CE4514B1D1AE551451A18E7514C1D1BE951552922E951552922EB514E221DEC514F2720EE524D2620
EF52572A23F1514C251FF3514F2E24F451502B23F5514E2620F751522721F852562621F951552721FB51552520FC51582621FD5250221EFF5152231F
0053AA4A410153A74A4003529F463D055396423A06528F3F370753AB4A410953C45E4F0A52BB52470B52B649420D53AD433D0E539A3A3610536F2424
115389302E1253C04F461453E06E5B1653DB6A581752EC876A1853EF83681A53E064561B53EA7B631D53D0594E1E52F27D661F52E579622153D26454
2253F772612353EA695A2553D2594E2652CA5F502853C7584C2953CC65542B53DC6E5A2C53F1866A2E53CC5E502F52D25B4F3152DB544D3252ED5F55
3353E95A523553D6524B3653C54A4538539B37343952A338363B52C146423C52BE46423D53B0413D3F52C549444052AD423D4152EF62574352F67562
4453E36F5C4653DA6E5A4752CF62534953C961514A52A13D384C52D4514A4D53CA4D474E53CF4F495053B2433E51539F3D385353C84F475453E85D54
5553C150475753D461535853E56C5B5A52AC51445B52CF64535C52C261505E53E6735F5F53EA74606152C65D4E6353D169566452BB5B4B6552BB5B4C
6753C561506852B555486A53DD735D6B53B85B4B6C52DC6E5B6E52D568566F53BF64517153C86A567252CE795E7353D5725C7452AE614D7753AE614D
7853C86F587953A953457A53BB5B4C7C53B85D4C7D52C25F4F7E53D6725B8053D1775E81529B4C3F8352B657498452C25A4C8553CE65548752BF6753
8953B967518A52A252438C53B95C4C8D53C362518E52BF5E4E9052D2705A9253B6644F9353C169549453A657469552B05F4C9753AD5E4B9852B95649
9A52B259499B53AF53469D53BA57499E53B85046A053B74D44A153A9403BA353B74942A453B75045A553C05B4DA652B7604EA853A94E42A953B6594A
AB53AB624DAD53B6614EAE52964C3EB0539B4B3EB1538F3A34B252983935B352812E2CB552842F2DB6538A322FB852822F2CBA538C3531BA5288332F
BC52943B35BE5385332FBF53913B35C053974038C15395463BC3527F342EC55382332EC653893430C75382312DC952893732CA53984D3FCC52814B3A
CD53915542CF526B3C30D0527E4235D1538B5240D353753D31D45271372ED653804035D7526E372DD8536F312ADA525D2924DB525E2C25DD5253201D
DE5251201DE0524D211DE153471B19E2533E1615E453471A18E5524C1C1AE753401716E8534D1D1BE953481E1AEB524B201CEC5350241FEE524D2620
EF534B231DF1534D2820F253582F26F353543126F552532721F65350241FF853542420F952582621FA5351231FFC5253241FFD5250221EFF53542822
0054AA4A410154A849400354A94A410554A1483E0654A2473E07549A443B0854AF53460A54AF47400B549D3E390C549D3C370E5487302E10547B2828
1254D35E511354DD5F531454C6564B1654CC63531754DD755E1854C965531A54DE64561B54DB715C1D54E75C531E54E059511F54C65B4D2154E06054
2354D1594E2454BD4D452554BA4E452754D05F512854E576602954F481682B54F778642C54FA856B2D54CF5D502F54C54C463054C94E473254BB4E45
3354C850483554DB524C3654B6423E3854A73B3839549735333B54B5423E3C54B3433E3D54C64A443F54B5423E4054E4564F4254C34B454354BF5147
4454D061524654E76D5C4754D769574854B855484A54C352484C54B5433F4D54A53C384E54DD574F4F54B3423E5154A73F3A5354C84C465454ED5D54
5654BD50465754B149415854C8594D5A54D9705B5B54E682665D54B1624E5E54B5594A5F54DF6E5B6154C268536354D165546454E56D5B6654C55F4F
6754CB64526854C765526954D16E596B54D879606C54C164516E54CC70596F54C16C557054D4745C7254EA84687354D1705A7554C366537654DC7B61
7754B9634F7954C962527B54B85A4B7C54AF54467D54C669557F54C765538154C66B558254BF65528354C962518554CC60518654B75C4C8854C86E58
8954C16D568A54B6624E8C54B75B4B8D54CA66538F54C363519054E57E649154CB795E9254BE6E569554BC604E9654B75D4C9754AE5D4B9954C55F4F
9A54B857499C54B157489C54B157489F54A84B41A054B34841A154B84D44A254B44B42A454B25246A554BE594BA754AF5647A854BF5F4EAA54B35D4B
AB54B25B4AAC54AD5D4BAE54A05042AF549D4D40B154993E38B254923733B35485302DB554933733B754A33F39B8548A2F2EB95487312EBB54953D36
BC54933A35BE548C3933BF54943F37C054923D36C154964239C354974139C554863630C65483332EC754843C33C9548D4238CA548D4338CC54904E3E
CD54874F3DCE54865541D054885440D2548C513FD2548C513FD454774134D6546E312AD75470302AD954642A25DA54622723DB545E2622DD54602522
DE5458221FE0544F1F1CE154451A18E254451A18E454461918E554441918E754451918E9544A1D1AE9544A1D1AEB5451231EEC544B211CEE544C2720
EF544D251FF154502B22F2544F2721F454553528F554543227F754552721F8544E231EFA54552922FB54532822FC54552822FE54522520FF5450241F
005596443A025697453B0355AA4A410556A649400656A94A400755A3493F0956B54A430A56B548410B559B3D380D559237330F567425250F55702525
1156AA443D1355D4584E1456C14A441556F364591755EA78621856D6715C1A56E664571B56DC564E1C56DF59501E55E05B521F56E862562155DD5A50
2255B648412455ED66592555D35C502655CC5F502855CE60512955D7715B2B56CD584D2D55FE75632D55FE75632F55C651483055D661533256BD4F46
3355D3534B3556C551483656CF544B3855A33A3739557523243A569934333C55D24F493D56D5504A3F56BB433F4055C94A454256F364594355EA6558
4556D25B4F4655E86D5C4755DA5A504956BF4A444A569B3A364C55B6453F4D56C54B454E56BB45415056CC4D475156B5443F5355C64C455456C75D4F
5555C250475756E177605856C069545956CD715A5B56DB785F5C56D87E625E55C361505F55C660506156D87B606355B75B4B6455BF5D4D6556C76553
6656C867546855C769556955CA69556B55CB6A566C55D37C606E56DC765E6F56D36E597055E780657256DD7E637355CA6B567556DF7C627656DE7C62
7756B5614E7955C3604F7B55CD6A567C56C25A4C7E55CB6A567F55B9604E8056C562518256BA5E4D8356B355488555D461538656DD69588856DE705C
8956B159498A56CB67548C56BC56498D55C161508F55C362509055DF78609256CB725A9355C064519455AD55479555B25A4A9755A355459856C4604F
9A56A854459B55AB4B419D55C461509F55B35346A056B9594AA156B35346A356C96D57A456944F3FA656B55648A756B45246A855BF6250A956AA5144
AB55B9634FAD55A45646AE55B5624EAF55A64E42B155A2463DB2559F3D38B455822E2CB55685312EB656692222B85689302EB9557E2C2ABA55933934
BC56AA403BBD56983C36BF569E443BC0569C423AC256954138C4567F3730C555873C34C655823A32C7558A4338C955873A32CB56954339CC5691463A
CD568E4A3CCF5584493AD0557E4838D2567E4437D355834437D455824236D65577342DD7556D2B27D9566A2825DA55642723DB55682B26DD5555211E
DE5559221FDF555D2622E155431917E255451A18E455421817E5553D1615E755391513E8553F1615EA55481C19EB55481C1AEC554E231EEE564E2720
F05648201CF1564D2921F355522E24F455563127F55558382AF755522821F855542822F95650241FFA564F231EFC5550241FFD56552722FF55542621
0057B756490157B752470357B35146055797453B065796443B0757A14F420857B352460A57CB544B0B579C3E380D579235320F576A22221057B1413D
1157C74D461357AA413C14579E3D381557CF564C1757C268531957D660521957D660521B57C84C461C56DF59501E57D9524C2057D6524B2157C34C45
2257C054492457D5594F2557E166572757DE6D5A2857C264512957CF60512B57C9554B2D57CD594D2E57E95F552F57D65D513057EC715F3257C65048
3357C44D463557D55B503657DB59503857A43937395787282A3A57B03F3B3C57C349433D57CC4B463F57812E2C4057BB44404257A73D394357A83F3A
4457B547414657E557504757CA4C464957D050494A579F3C374B57C248434D57C248434E57AB3E3B4F57CD4D475257D3574D5257D3574D5457D87D62
5657D3735C5757E37E645857F798745A57D0795E5B57EF8B6C5D57D2795F5E57CA6E586057C56A556057C56A556357B6604E6457BE63506557CA6553
6757DB6F5B6857CD63536957C6594C6B57D56B586C57B85C4C6E57B85B4B6F57CC64537157D269567257D6785F7357BF6C557557C96D577657D0745C
7857C870597957C462507B57D36A577C57B8584A7D57C45C4E7F57DD6C5A8057D36E598257CA60518357B356488557C354498657C254498757D96656
8957B95D4D8A57AA55468B57B7594A8D57BC63508E57CC69559057C361509157D36A579257D7775E9457AC57479657D46D599757AD5B499857BD6551
9A57BC5D4D9B57A24D419C57A14C409E57BF62509F57BC5D4DA157AD5345A257D26A57A357C76A55A556BD604FA757A85043A857BA6350AA57A94E42
AB57BF604FAD57BA5347AE57BE5C4DB057AE5144B157AB473FB257AD4E43B457752726B557742927B757732525B8578D3330BA57782A28BB57913733
BC57933733BD579F413ABF57953E37C057984039C25792453AC357874036C55793483BC657974B3EC757944B3DC957903C35CB578C3C34CC57883C34
CD57853B33CE57884237D057814135D1578F4E3ED357733E32D557803E34D65776352ED7576A2926D957672724DA57712B28DB57672824DD575B2320
DE5757211EE0564F1E1CE1574A1C1AE257441918E4573B1514E657441918E7573D1615E857421917EA57421817EB57491C19EC574A1E1BEE574F2720
EF574D2821F05747201CF257502C23F357522821F557542922F757502620F85750231EF957542621FB57562822FC57542721FD57542721FF57522520
0058B95C4C0158C15F4F0359BA5C4C0458B652470658B352460759BE5B4D0958B047400A58C04D460B58A2403A0D589237330E587C2D2A0F59A7413B
1159B749421259AD433D1458BA4A431658D9705B1758C86A561859AB53451958B647411B59CA4D471C59CD4D471E58CD4D471F58C44A442158C65148
2359B248402458CE5C4F2558DB67572658CE65542858D864552958D260522B58CF534A2C58CE524A2D59D3554C2F58C6554A3158D866563258C65249
3458B54C433559E466573658B548413758AC3F3B39589D33333B59B5423E3C58C749443D58D7504A3F59B5433F4058A73E3A4159CC4E484358B2443E
4459C5564B4659B64B434759E85D544958D050494A58993A354B59A73E3A4D58CC4C464E58BC48425058C74C465158D15D505358F2866A5458DB8164
5558C56A555759C971595858E98E6D5A58D17A5F5B58DF81655D58CC7B5F5E58E388695F58D1715B6058C26C566258DA755E6458BE62506559C76653
6758E2715D6859BF5F4F6A58C35D4E6B58C45E4F6C59CB564C6E58C75B4E6F58C1564A7059C3554A7258E47B627358DD6E5B7559D5705B7658E37760
7858CC6A567959D8715B7A59B258497C58C45E4E7E58E5745F7E58E5745F8059CE6B578158DF735D8359B05C4B8558C85C4E8659CB61518859EA7D65
8959D5775E8A58B75E4D8C58C96B568D58B35A4A8F59C762518F58E979629158B75A4B9359DB725C9558CC66549658BE604F9758AF57489859B05848
9A58BC5E4D9B58AE59499D59B15B4A9F58B25547A059B75649A159D96455A258AA4F43A459BF604FA558A24E41A758A24F41A859AD5E4BAA58A64E41
AB59AB4940AC59AB4A41AE599A3F38AF58B75247B159B64B43B258B35246B458772827B5595C1A1CB758672121B8587E2D2BB959641F1FBA58722625
BC58953834BE59993A35BF589B3B36C059983C36C2589F4B3FC35893453AC5588F473BC658934F3FC758974D3FC958893732CA58934038CC59863831
CD58853932CE588C463AD058894036D2587E4135D358924F3FD459873D34D6597F3830D7586E2A27D8586C2825DA586E2A26DB58662724DD5855211E
DE585F2321E05855201EE1585F2521E258491B19E4594C1C1AE558431917E7583C1614E8593E1715E958501E1CEB59441918ED58502821EE584E261F
EF584D2720F1594E2620F258532B23F459512520F558502821F759512C23F859512520F958542822FB59542520FC5852241FFE58542520FF58552520
005AB7574A015AB256480359BA5C4C055ABE5C4D065ABD5F4E075AB3594A095AA8443D0A59B1453F0B5A9A3A360C5AA63F3A0E5AA03E39105ACC524A
1159B74942135AB85046145AC668541659D2735C1759D3725B1859AB53451A5AC44B451B5AC34B451D5AB946411E5AC049431F5AAB413C205ACC554B
225AD35A4F2359B248402559D86153275AF16C5D285ADE5F53295ACC584D2B5ABF52472C5ADC60532D59D3554C2F5ADB6053305AE777613259DE6E5B
345ACC6352355ABE4F463659C9544A375ABF524739598C2E2D3A5AAC3E3B3C5AB8423E3D59C148433F5AB74540405AAC463E425AD65F52435ADB5D52
4459C5564B465AB74E45475ABB4641485AB945404A5ABF4B444C59EB62574D5AD55E514E5AE36C5B4F5AC65F4F515AC46250525ADE715D5459E68267
555AE67C64575ADA7E62585ADA7F635A5AF093715B5AFF99775D5AFF98785E5AEB8A6B5F5AE78669615ADC89696259D57B60645ADB715C655AD36153
665ADF6B5A685ACA68556A5AC251486B5ACA5A4D6D5AC852496D5AC852496F59C25147715ABF594B725AC3594C7359D36454755AD45F52765AEF7360
7859DF705C795AD266557B5ACD66547C59AE55477D5AB6594A7F59D96E5A815ADA6F5B815ADA6F5B8359B05C4B845ABB604E8659CB6151875AD46B58
895AC464528A5ABD614F8C5ABF604F8D59C362508E5ABF5D4D905AC162509159C86251935AD66F5A945AB1604D9559BD594B97599D4A3E985AB15748
995ABE63509B59B4594A9D5AB55E4C9F59BD574AA059B75649A159D96455A25ABB5649A45AC86352A55ABE5E4EA759B26650A85A8A4A3BAA5A97453B
AB5A994038AC5AAF4A41AE5AA24A3FAF5A9F3F39B05AA3423BB259BF4E45B4597A2B29B55A611C1DB65A671E20B85A6A2222B95A632020BB5A8A312F
BC5A88312EBD5A8C3430BF5A923632C15A994239C25A97443AC35A964139C55A944239C659964A3DC859904439C9598C3F36CA59873932CB5AA1463D
CD5A8B3B34CF5A854035D059833B33D15A803730D35A81352FD459873D34D65A7F3931D75A78312CD8596F2926DA5A732D29DB59702A27DD5A6F2C28
DE594B1C1ADF595F2421E15A471918E25A551F1DE45A4A1B1AE55A421917E65A3E1715E85A421917EA5A461A18EB59441918EC5A411817EE5A532821
EF5A48201CF05A51221EF25A552C24F45A4F231EF55A51231FF65A4E241FF75A502D24F959562721FB59542520FC5A572520FE5950211EFF5A4E201D
005BCF6052015BC85D4F035BB8584A045BB6584A065BC45E4F075BBB5549085BAE49410A5BA5413B0C5BA9413C0D5B7D2C2A0E5BB3453F0F5BAE453E
115CC65148125BA3403A145BC66B56165CD86455175BD86354185BBE4E45195BD2544C1B5BC34E461C5BCB4E481E5BC14A44205BEB6156215BCC5149
225BE35A51235BD85A50255BC24E46275BC14944285BC24C45295BCB51492B5CDF564F2C5BD95E522D5BD9574E2F5BD85F52315BEC8267325BD3745C
335BDD725D355BE26858375BD95A50385BB14C42395BB4453F3B5B9433313C5BAF403C3D5BAA3D3A3F5BD9594F405BE36054415BDB6355435BE45A52
445BE16356465BEE5D54485BB3453F495BDA5E524A5BCA5B4E4B5BA74B404D5BBB594B4E5BD06856505BC76D57515BDE735E535BD4735C545CE18768
555BEB886A575BD77D61585BF894735A5BD17B5F5B5BCC735B5D5BE97C645E5BF4886C605BEC9471605CEC906F625BD78666635BE28266655BDD735D
675BEA7560685BD26755695BE0755F6B5BCD65546D5BB350456E5BCA62516F5BC0594B715BC3574B725BCD554B745BC85D4F745BC85D4F765BCD5A4E
775BBC584A795BB953477A5BC15A4C7C5BBA5D4D7E5CD15E517F5BC56552815BEE7B64825BCA6955835BDE7B62855BB65E4D855BB65E4D875BDC735D
895BD16A578A5BB657498C5BB655488D5BBF604F8E5BCA6955905BCF6D58925BBF614F935BCC6E58945BC36E57965BC46C56975BAB5647985BB15B4A
9A5BB9614F9B5BAB56479C5CB053469E5BA54F429F5BBE5E4EA15BDC705CA25BBA5347A45BC56653A55BA05344A75BCA7A5EA85BA75E4AA95BA95A49
AB5B974139AC5BA3473EAE5BAE4D43AF5BA8483FB05BA13D38B25BA6423CB45BA2473DB55B662121B65C712424B85B661F20B95B611E1FBA5C521819
BC5C722726BD5B8D3431BF5B87322FC05B9C3A36C25BA5493FC35B9A473CC55B9C483DC65C964038C75C923D36C95B873731CA5B8F3833CC5B953A35
CD5B913D36CE5B853932D05B834236D15B853A32D35B823731D45B863731D65B874337D75B833630D85B702B28DA5B7A2E2BDC5B732F2ADC5B732F2A
DE5C6B2926DF5B622622E15B4D1B1AE25B4E1B1AE45C501E1CE65B431917E75B461C19E85B431A17EA5B451A18EB5B411816ED5B451B18EE5C4E1E1C
EF5B4A201CF15B4D241EF25C4E241EF45B4B201CF55B50241FF75B552A23F85B552721F95C512520FB5B53221FFC5B4C1F1CFE5B4E1F1CFF5B481C1A
005D9E463D025DA4483F035D9D453C045CCF6052065DCB6252075DC15047095C933B360A5CA2403A0B5CC24D460D5DA73E3A0E5CB948420F5DDE5950
115DC55048125DDB6C59145DCD5E50155CD96656175DD55A4F185DD2534B1A5DB645401B5CAF433E1C5CB947411E5DC247431F5DAE403C215CB4443F
225CD9554D245DE65A52255DCA5249275DDC6355285CCD544B295DE064562B5CDF564F2C5DC64A452E5DD3544C2F5DDE6456305DD4785F315CF0876B
345CD06353355DDF6757375CD96958375DC7554A395DA7403B3B5DD34E493C5DBE47423D5DD0514A3E5CD65B50405DE26155425DE36255435DD4584E
455DE26758465CD8554D475DEB6F5E495DD862544A5DFE75634B5DCC67554D5DC36E564E5DEB84684F5CDA6F5B525DE98167535DE78568545DEB916F
555CDB8164575DE18467585DE28567595DE281655B5DD1715A5C5DDD735D5E5DF57B65605CEC906F615DE79470625DD37C60645DED896B655DE78669
675DCB6654685DD86354695CE976616B5DE56B5A6C5CD463536D5DD96F5B6F5CC35F4F705CD16454725CC24F47745DD36856755DCA6050765DC76151
785CC35C4D795DD9705B7B5CCB65537C5CB75B4B7D5CC965537E5DC25B4D805DBC584A815DCE6353835CD6775E845DF18469865CA75747875DB56550
885DCB69558A5DB25C4B8C5DBD5E4E8D5DAC5E4B8E5CC76352905DC16451915CC76B56935CCC725A945CC27058955DAC654F975DBA6C54985DC26D56
9A5DAE604C9B5CBD5C4C9D5DC465529F5DB159499F5CB05647A15CB65A4AA25CBD594BA45CD66E5AA55CCB6C57A75DC5755AA85DBD6853AA5CAE5E4B
AB5C93443AAC5DA64D41AE5DB35346AF5DA2403AB15DB94741B25CA4453DB35D974038B55DA23D38B65D6A2322B85D6B2122B95C531819BB5D4F1718
BC5D601E1EBD5D85312EBF5D8D3531C05D7B2C2AC15C84312EC35D8B3330C45C9F3D38C65D83312DC85C924037C95D91453ACA5D904238CC5D903F37
CD5D944A3DCE5D8C4E3ED05D854739D15D8A4137D35D904238D55D7D312DD65C7A342DD75D76342DD95C722B28DA5D6D2A26DC5C7D3730DD5D6F2B27
DE5D551E1DE05C561F1DE15C501D1BE25C511E1CE45C501E1CE55D411816E75D4B1E1BE85D411917EA5D3F1816EB5D441A18EC5C3E1816EE5C4E1E1C
F05D562520F15D4C241EF25D4B231DF45C4B201CF55D512520F75D562420F75D562420F95D50221EFB5D3F1917FC5C421A18FE5C3D1816FF5C3F1917
005EBD5348025EA74A40035EA0473E045E9F463D065EC65E4F075EB84B43085EAC463F0A5EB348410B5E9A38350D5EAD423D0E5EBA4942105ED76053
115EC8564B135EDE6858145ED96656155ECA564C175EC74D46195EC44C461A5EB1453F1B5EBD48421D5EC149431E5EAB413C1F5EB2423E205ECA4C46
225EC04742245EB6433F255EBE4842265EBE4E45285EC04F46295ED55A4F2B5EBB49432C5EBB45402D5EB7423F2F5EDE6958305EEB7D65325EBE6350
345EBC6551355EDB6053365EDA564E385ED0544B395ECA544A3A5EB6433F3C5EC145423D5EDC514C3F5EBB4842405EC75148415EEE695B435EC05047
455EFF7564465EF3715F475EE46758495EAF52454A5ED567564B5EFB856B4D5ED07D604E5EDF7961505EDD6E5B515EF48268535EDF7F64545EED896B
565EFF9B78575EF2906F595EDC80645A5EC56B565B5ED76B585C5EC861515E5EDC6C5A605EE58065615EE48769635EDF7B62645ED97C61655EF08569
675EE26C5A685EDB67576A5EDE63556B5ED35F516C5EE26A596E5EE1735E6F5EF18067705EC46251725ED26856735ED66957755EDB715C775ED16253
785EDF6959795EDB6A587B5EE579627C5ECA6C577D5EBD62507F5EB55E4C815EBC594B815EBC594B835EDB6B59845EE87962865ED9785F875EBA6450
895ED86F5B8A5EC46F578C5EC76C568D5EC26E578E5EB76751905EB76550915ED3795F935EB97A5B945EB97B5C965EBC7459975EAE6951985ECF715A
995EB965519B5EAA5B499D5EC969559E5ECE6855A05EAD5C4AA15EB15949A25EBE5D4DA45EBC6A54A55ED0745CA75EC47159A85EC56D56AA5EBF5E4E
AB5EBC5A4BAD5EA7453DAE5EB24B42AF5EB24F44B05E9F3D38B25EA8453DB45EA1453CB55EA03E39B65E722525B85E6A2122B95E732324BB5E601D1E
BC5E611E1EBE5E913733BF5E8F3833C05E8C3531C25E7F2D2BC35E7F2E2BC45E88332FC65E903733C85E873832C95E96463BCB5E883C34CC5E874036
CD5E945140CF5E8F5140D05E85493AD15E853C33D35E843630D45E7D312CD65E742F2AD75E863C34D85E76382FDA5E732F2ADB5E742C28DD5E622422
DE5E5A201EE05E541F1DE15E531F1DE35E56201EE45E4D1C1AE65E4F1F1CE65E4F1F1CE85E471B19E95E461B18EB5E461D1AED5E3C1816EE5E4B1D1A
F05E491F1BF15E4F251FF25E4A251FF45E50221EF55E582922F75E4F201DF85E532620FA5E542822FB5E471C1AFD5E441B18FE5E431A18FF5E401917
005FC6584C0160CF5D50035FCA594D0460D96053065FC25349075FA4413B0960AF48400A5FB749420C60802B2B0D60C349440E60D9594F0F5FE26658
115FD95E52135FD96254145FCA584D155FBB4B431760CB4D47185FCB4F481A5FC349441B60C54C461D5FC349441E60D2534B1F60DC564E2160C35349
2260E15C52245FBA4440255FC14D452660C9574C2860EF7561295FD15C4F2B5FB1433E2C5FBF48422E60EF5E552F5FD96555305FD66153325FC06D56
3460E16E5C355FD3564D365FC45148375FE05D523960CA50483A5FB7433F3C5FB0403C3D60BA45403E5FD4504A4060DE544E4260F7685C435FCA5B4E
4460D1544C465FDB6857475FE06556495FC96A564A5FC466534C60D3785E4D5FC4785C4F60BD6350505FDE725D515FCE6F595360F084695460D0745C
565FE388695760F4856A595FD66E5A5A5FCB69565B5FAB52455C5FD86A585E5FD668575F5FFF826B615FE784686260D7755E6460CE6755655FD76C58
675FC7544A685FD75D51695FDD65566B5FDF69586C60D86D596E60C162506F5FD8735C7060D66F5A725FDF7C62735FD7765E755FE5735E7660DA6F5B
775FD16956795FCD5D4F7B60BE614F7C60D567567E5FC86A557F5FDA755E805FCA68558160D16252835FC96251855FDF8165865FAB5D4A8860CA765C
8960D8785F8B60D27A5F8B60D27A5F8D5FD37F628E60E38B6A9060C2795C915FC3765B9260DE9770945FC88865965FB873579760A6674F985FB66651
9A60B76D559B60AF604D9D60BD6D559E5FBD63509F60B0624EA160B45849A360B6604DA460D9745DA55FC66D56A65FD4755DA85FC16150AA60B64B43
AB5FB84F45AC5FBD584AAD60B64E44B060AD5647B160B95347B260C66553B3608E3F36B55FB74B43B65F9B3835B860641E1FB95F6B2021BB606B2021
BC60722425BD5F7A2B29BF60A3453DC05F83312DC25F6E2524C360702424C45F82302DC65F8C3531C85F883A33C960924037CB5F9C463CCC5F924339
CD5F974F40CF5F834739D05F964D3FD25F873B33D35F843731D45F7E312DD65F7E352FD76081342ED95F772E2ADA60712927DB606F2826DC5F602321
DE606A2825E05F5C2320E260612422E25F54201DE45F59221FE55F58221FE760431917E85F481D1AEA5F491E1BEB5F481E1AED5F4B201CEE60481D1A
EF5F52201DF05F4E211DF260562B23F460522A22F55F491D1AF75F481D1AF85F4C1F1BF95F53221EFA604C201CFD5F471D1AFD5F471D1AFF604D1F1C
0061BC52480161B851470361C3574B0460D960530661A6443D0761B54B430861C752490A60C14C450C61AB3F3B0C60802B2B0E60D9594F1061B0453F
1161D0524A1361BC4C441461C64E471561D4574E1661B546401861CC4F481A61CE4F481B61D04F491D60D0554C1E61BB4B432061D75C502161D0514A
2261DA544D2361D2584E2561E16D5B2761B94C442861D864552961EB6A5B2B61DE5A512C61D04E482E61E0574F2F61FD7C673061EC79633261EA8267
3361D564543560B14F443661EA66593761DD5D523961CD4B463B61CD51493C60AC403B3E61BA45403F61A93F3A4061CD4D474261EC5B534361CD534A
4561E86B5B4661EA705E4861F175614961FF9D7C4A61D7725C4C61EF866A4D61FF9A794E60BB6C544F61D2745C5161E784685361DF745E5461DD735D
5561D76F5A5761E776605961CE67555A61CE64535B61D45F525C61EC6E5D5E61CA5D4F5F61C1604F6161E47A626261D1725B6461CA64536560BE5A4B
6760B750456861CD5D506A61D55E516B61DD64556C61F07B646E61CD65547061E77D647061E77D647261CF6A567360E77A627560DF745E7661E6735F
7861EF83687961EA81667A61DD745E7C61DA725D7D61E27F647F61D16D588061C464528261C561518360BB5F4E8561F78E6F8661E58B6B8861D4745C
8861D4745C8A61DC81648C61C372598D61D3795F8E61D380639061CC8B679261C183619361E299729561C787649561C787649761B574589861B66C54
9961EC916F9B61A359479D61BC6B549E61C06A54A061A05746A161964D3FA361A75D4AA461954A3DA561D7715BA760C36150A861AC4D42A961B04D43
AB61C14D45AD61BC4C44AE61B24F44B061A75646B160B95347B261BA604EB4619E3D38B5619E3C37B660A23D38B8615C1A1CB961682121BA61611F1F
BC61762626BD61742826BF60A3453DC061963D37C2606A2322C361662121C561993A35C661A1443CC7609C473CC9618E4238CA61843932CB61914439
CD619B463CCF608E503FD0618B463AD161893D35D3618A3A33D56184332ED6618E3732D761792D2AD861873731DA61692724DC616F2A27DD61602522
DE61652724E061612522E161762D2AE261692925E461652723E56156211EE76154221EE861481F1BE96149201CEB614E251FED604D201DEE614A1F1B
EF61481C1AF161491F1BF261502A22F461502821F5614B221DF761421917F861441918F9613D1715FA614C1E1BFC614B1E1BFD61491D1BFF6150201D
0063A6453E0163A4453D0362C3544A0462B955490662AB453E0762C353490862C04F470A62852F2D0B626A23230D62B745400E62BF4F460F63DF5F54
1162C14E461362D6564D1462C44F471563D0554C1763BC47421862D1504A1A62B646401B62C049431C63C047421E62C94E472062DB544D2163D8534C
2262D9524C2463CD584D2562F26A5C2663D660522862BB584A2962E568592B62CD524A2C62E3564F2E63D66F5A2F62F478643162DC7F633262D06253
3362DA5B513463D7544C3763B03B3A3762CF51493963B945403B62E15E533C62E862563D62BF4A433E62BB47414062CB4D474263DC524C4362DD564E
4462B24D434662F2715F4762F779644962E576604A62D966564C62D266554D62EA7E654E63E577615062DD6F5B5263C85E4F5262D068565462CD6453
5662D867565762D469575862D961545A62D462535C62DC61545D62E36C5A5E62D05F515F63D463546162D46D596262CD68556362B05F4C6563C86352
6762D765556863CC584D6A62CD5D4F6B62E065576C62ED6E5D6D62D461536F62D267557062D164537262CA67547462D265547562E7715E7662D56957
7862D46D597962DB755E7A63EB82677C62C06A547D62D1735B7F62D9755E8062C66C568262D46F5A8362E380658462C06E568662DA87678762DC8567
8962E17F648A63DD83658C62EB8B6C8D62E58E6C8F63E49B739063C485639263E39A729262CD8C689462D7926C9662DA8A699763C67A5D9963DB8064
9A62D485659C62B96C549D63D17B609F62C3755AA062B5624EA162A75646A362C9765CA462A85E4AA562AA5948A762AC4D42A863AD443DAA639B3A36
AB62B94641AD62C2594CAE629A463CAF62AC5446B163AE604CB363B3594AB363B3594AB562963C36B762A4453DB863933833BA62672121BA62672121
BC63832C2BBE62752827BF62A8413BC062903632C1629C4139C363953633C56287322FC6629B3F38C8628E3C35C9638C3531CA628B3C34CC62953D36
CD63974D3FCF62995946D0628F4B3DD262893731D362914037D4627E302CD6627B2F2BD7627D302CD8627A2D2ADA636A2724DB63732C28DD62803630
DE627E342EE0636D2A26E163632623E2626E2B27E462612522E562632623E762562621E863582621EA6250231EEB624F2620EC62512921EE624E211D
EF634E1F1CF063481D1AF262552C24F3634B231EF56354221FF6634F201DF863421917F962331111FB624B1F1CFC6250201DFD624E201DFF6351211E
0064A0483E0163A4453D02649C453C0564B84D450664D4584E0763C8584C0864BB4F460A63A33E390C649D3A370D64B246400E64DA62541064BF4F46
1164CE544B1364AE433E1464E75D541664D7534C1763BC474218649C39361A64C349441B63B1413D1D63B7433F1E63C84C462063C84C462163D8534C
2264E75A522364E263562564EA66592663D660522863DE67572964DB5B512B63D6524B2C64CD51492D64E86A5A2F63F27C653163FF7F6A3264CA5B4E
3363CD534A3564B7443F36649A33323763B03B3A3964C449443A64DE5D523C63D65B503D64D6544C3E64CE4C474064D44F494163D14E494364F56258
4464DA5F524664DE5A504864E261554964DF5B514A63E85D544B64CF544B4D64FF72644F64CC584D5064D1544C5164BC4C445263C85E4F5463D85D51
5663C4594C5664C966535864B54F455A64D65D515B63CB574C5C64B74D445E64FC75635F64D065546163DE725D6264E378616464C350476563C86352
6664E363566864EB695A6964C7574B6B64CF60526C63D362536D64F06D5D6F63E76B5A7164DF5D527264DF6A597463D167557564D069567764D87C61
7764D87C617964DE775F7A63EB82677C63CC715A7D64D4715B7F63E37E648164E783678264DA7E638364EF8C6D8463D981648664CA755B8764DA8164
8963EF906F8A64CF7D608B64EC94718D64FBA97E8F63E49B739064F4A67B9264DA916C9364E499729464BF805F9563D488679764D080629964AD6A51
9A64CA7D5F9B64DA88689C64BB75599E64BF6C559F64CE6C57A164DA775FA363D8765EA464BE6853A56492483CA664A8453DA8649C3C37A964B0453F
AB639C3A36AC64953E37AD64BD5B4CB064CB6754B164D06F59B2649E5544B363B3594AB5649F423AB664AB4B41B864A94B40B964A2403ABB64792928
BC64742626BD64842D2CBF64722525C06482302DC2649F403AC364A0413AC4649B3B36C6648F3632C7639B3F38C964842F2CCB6493443ACC64A25042
CD649A4A3ECF6497473CD064954239D164833731D2647D3930D56478302BD66383322ED7646C2825D964682724DA647A2E2BDC647F312DDD647C302C
DE637B312CDF646E2B27E1646B2C27E2635E2421E464602422E5635E2421E764612C25E8645B2823E96450211DEB64542621EC6450221EEE644E221D
EF644B1E1BF1644D241EF2644C221DF464552621F56354221FF76450201DF863421917F9643C1615FB644C1F1CFC6451211EFE644F211DFF644D201C
0065BA52480165B751470365AB51440565B049410565B049410765D3574D0866C053490A6588312E0B659839350D65AF47400E65C85A4D1065CA5249
1165CB4E481265C34B451465D9574E1666B1433E1766C84B461865B4433E1A65AC403C1B65C949441D65DF544D1E65CC4D471F65B945402165D6524B
2365E1574F2465DE5A512565DC5A502665E063562866CB594D2A65E862562B65D666562C65BF594B2E65C06A542F65CC5E503066FC6F603265D2524A
3366C248433465B03F3C3665892A2B3865C143413965DB514B3B65D3534B3C65E260543D65B946403F66D84E4A4065B1423D4165B2403D4365CE4B46
4465FF61594665CA4D474765EA5B534965CF4A464A65C248434B65AC3D3A4D65CD49464F66A839375065D4504A5265BE43405365C348435466952F30
5665C5544A5765C850485865C04C455965BA4B435B65CC564C5C65D95B505E65E56C5B6065D7745D6165F183696265CE66546365E06A596565CA5149
6665B845406865BB4E456965D1594E6B65D65B506D65CA5B4E6E65E364566F65CB584D7165C550477265C752497365C2554A7565E2705C7665CD6D58
7865CA6D577965D0725B7B65D46C587C65E476607D65DE7B627F65CC68558165F6866B8165F6866B8365F2896C8465EE8D6E8665C96E588765C56955
8965CF7D608A65C073598C65D782648D65ED93708F65F49B759065F6A47A9165CA84639365E098719466DA956E9566E498719766AC68509965BD7358
9A65C27C5E9C66C46D579D65B966519E65C96F58A065C66C56A165AB5C49A366AC5546A465EA7E65A565CB6051A765A44A3FA865893731AA669A3B36
AB65B84D44AC65B75247AE65B15849B065C16552B165B9614FB265B2644FB365A05142B565A3493FB665953E37B765A14C40B965A24B40BB65923532
BC6589302EBE65752727BF65822E2CC065762827C2667D2B29C365943934C565A6403BC665983935C865983E37C9659A423ACA659D433BCC669E4D40
CD658E4138CF659C443BD065913933D1659A443BD3658F3A34D465823630D6667C2D2AD86585332FD86687332FDA65893932DB667C2E2BDD65742C29
DE6583322EDF656F302AE1656A3029E3656B2B27E465672825E5656C2F29E765622924E8655C2A24EA664F241FEB654C1F1BED65592521EE6550231E
EF654E221EF1654C221DF26551241FF36544201BF565421A17F765592420F865501F1DF965461B19FB654A1E1BFD654C1F1CFE654A1F1BFF654D201C
0066BB52480267A2473E0367C75E500566CA5B4E0567CA61510766C351480867C9544A0A677929280B679436330D67DE61540E66CA544A1067EC5C54
1167C64B451366C14B441467D050491567B746401766C84B461867BE49431966B946411B67B3413D1C67CA4C471E67C147431F67DC554E2167C44A44
2266C94B452466DC534D2567D7564E2767EF695B2867E561552966D4584E2A66E466582C67F483692D67ED8B6C2F67C553493067E1574F3267C15248
3367AF423D35678B2B2C36678E2E2E3867B73F3D3967D14D483B67E960553C67DB564E3E678E2C2D3F66D84E4A4067C145414166A63C3843678C2B2C
44678F2D2D46677D26274766D54C4849669E37354A66A235354C678D2B2C4D677B25274E67A636365067912C2E5166902D2E53678427295467992E30
5566A536355767902E2E58669B34335A677F29295C679B35335D679132305E67A63B385F66E25D536067D2504A6266C55E4F6467EF63586566D3584E
6766E85B526866E159516967C64C466B66B5453F6C67C04E466E67D66C596F66CE5B4E7166C4564B7267D866567467CF6C577566DF735E7666C0604F
7866C967547966CD6D587B67BB65517C66C563517E67E85E547F67EA6B5B8167FC73628266DE755E8366D4725B8466E37C638666E479618767D46B58
8967F5856A8A66C8755B8B66C5745A8D66DC8D6B8F67CE88669067DD926D9167DE936E9366DC966F9467D58F6B9567BA785A9766AC68509867D68163
9967D78D6A9B67B86E559D679B4C3F9E66D168569F67C86B56A167BC6C55A366AC5546A466D96C59A666B85A4BA766A04F41A867A1483EA967BA4C44
AB66C05549AD67C16150AE66BB5649AF67C06752B167A45545B267BD6953B366BD6B54B567BC6752B667844236B867A85244B967A24B40BB67B15748
BC67A34B40BE679B3C37BF669B3935C06783302DC267903732C3677E2A29C567994038C6669C3E38C866934439C967963D37CA66984239CC67914138
CD669B3D37CE678B3430D0668D3531D16781302DD367752B28D4678A3330D5677F2F2CD76781312DD966933B35DA6788332FDB676E2725DD6782302D
DF66813730DF677B362FE16776382FE3676F322BE46770322BE5676C2E28E666692926E867602B25EA67532520EB664F201DED664E1E1CEE66481C1A
EF674C1F1CF066471E1AF266572621F4664D201CF567471B19F7663C1514F8663C1615FA673F1716FA673F1716FC66401817FD66451C19FF66431A18
006893433A016896443B0368BF54490468BD50470568C55A4D0768DD5D520868C752490A68A73D3A0B68AA3F3B0C68C94D470E68BD49431068C04B44
1168B545401268C84D471468D8524C1568D6524B1668CE4F491868E45F541968BF49431B68C54A451C68DC544D1E68C147432068A93F3A2168D04D48
2268C449442468DE544D2568C54A452668D6524B2868DA5E522968D465542B68F483692C68F78F702E68E0715C2F68CC52493168F564593268F7655A
3368CD4D47356887282A3668B63E3C3768B7423F3968CE4B463B68D4544C3C68D04F493D6888282A3F68AA3A384068A239364168A63A384368822729
456885282A46687521234768661B1E49688E292C4A68641A1D4C688625284D68952E2F4E68992F3050687B252751689E313253687520235468842528
5668A938375768A638375968A637365A689432315B689431305C68AF3C3A5E68AE3D3A5F68B7403D6168AB3A386268AE3F3B6468D04F496568C04943
6768CD4F486868CA4F486968D4534C6B68C14F476D68DC65566D68DC65566F68EA725F7168AE52457268AE55467368EE725F7568D4715B7668D66856
7768E16B5A7968CB6C577B68AB52457C68C35E4E7E68CA50487F68E05F548068CB544A8268E265578368DD69588468D466558668E56F5C8868D26152
8968E57A628A68DB79608C68D284648D68C481618E68D48A689068C888659268E89D759368F3A1799468D18B689568D789689768D285659968DC8B69
9A68BB76599C68C36A559D68BE67529E68AB58489F68C36351A168E87A62A268D86F5BA468A85144A568AA453DA768C4554AA868BC4B43AA68BD4E45
AB68B15145AD68B65548AE68C66452AF68AC5848B068D5725BB268AD5C4AB468BA624FB568AE5A49B668C76E58B868B95D4CB968B35749BB68B9614E
BC68B1634EBE689C4D40BF68B45A4AC168AC473FC2689C3C37C4688C3A33C4688C3A33C66899423AC868A24A3FC968A64C41CB688C473ACB688C473A
CE6881322ECF68903632D068632221D1685D1F1FD3687D2D2AD4685D1E1ED568591D1DD7687E302CD968672623DA68662523DB686D2825DD68682724
DE687E322DE0687E3C32E16875372FE26880342FE46873332CE568642925E768682C27E9686A342BEA685C2823EB684C1D1BEC68461B19EE684B1D1A
EF68491D1AF168461F1BF2684E221EF4684A1D1BF5684A1C1AF668401716F8683F1615FA68401817FA68401817FC684B1D1BFE68411917FF68421917
0069A84C41026ABC52480369BE5449046AD2584E0669B34A420769D45C50096A7A2C2A0A699D39360B69BB46410D6ACC50490E69CB4F481069C55249
1169CD4F48126AD04F49146AD9544D1569CA4C461669CE5049186AC64C46196AC74D461B69CF4E481C69C749451E69C649441F6AC54E472169CB4D47
226AC047422369B5423E256AE65B522769E36557286AD06B572A69E778622A69E778622C69DF6E5B2E69E665572F6AC04441316AC248433269B23E3B
346A81262834698E2A2C3669A43836386ABA403E3969C84B453B69D3504A3C69D14D483D697D25273F699E3534406A9031304269691E204369802427
456A942A2D46697A242647696D1E21496A701D214A6A7821244C697822254D6A8C2C2D4F6A76232550697D2526516A71202252698F2C2D546A802527
566AB43B3A5769A43837586AB53F3C5A69B43F3C5B69A73A385D69A93B385E6AA235355F6AA2363561698E2D2D6269AC3B3964698F2E2E656990302F
676ADB534C6869DD584F6A6AE161556A69D45C506D69DD63556E6ACE554C6F69D55B507169E26D5B7269F180677369F17E667569D66D597769C35D4E
776AD76656796ACE5F517B69B34C437C6AB945407D69B446407F69CA544A8069C951498269EE6257836AB95448846AA8473F8669D96354876ADF6556
886AD766558A69D6735D8B69F7886C8D69F2A2798F69F5A57B9069D08E69916AD9916C936AC3795D9469F49F789669E6916E976ACB765C996AE07D63
9969E8916E9B69CB795E9C6AD16D589E69BC614FA069AA4F43A16AAF5145A26AE2725DA469BC5B4CA569C15147A769B94842A86A9A3C36AA69DF5F53
AB69B75849AD69C66352AE69BC604EAF69D46E5AB069B45748B269BA5C4CB46AC56A55B569BF5E4EB76AA84D41B86AA84D42BA69B05346BB6AB55E4C
BC69A5624CBE69AE644EBF69C06B55C069BF5F4EC1699B463CC3699A4E40C56A984F40C66A98483CC76A8F4238C96990483BCA698C493BCC69A14D41
CE6A9D3F39CF69732827D06A5C1C1DD1695F1E1FD36A692423D46A8B3430D5696C2725D76A8B3D35D96981312DDA69712A27DC69732B28DC6A7F302C
DE69772F2ADF69813931E16A823E34E36978352EE4696C2C27E56A74332CE66A6D342BE86A6C342BEA69612924EB6A58221FEC6A53201DEE69481D1A
EF694E1E1CF1694D221DF269481F1BF4694A1D1BF569511F1DF6693C1514F7692E0F0FF9694D1E1CFB69321111FC69381413FD693F1816FF6A441A18
006BBC5349016BC0554A036BC25449046BC55349056BC6574C076BC3594C096B9036320A6BA03E390B6B9D3D380D6BAE47400E6BB0443E106B9A3935
116BA03936126BB64640146BCC5049156BD1514A166BB64540186BC45148196BB5453F1B6BCF4C471C6BB2423E1E6BCA4B461F6BDF544E216BC54A45
226BAE433D236BB94741256BCD5049276BED7360286BE5725E2A6BD56E5A2B6BCA564B2C6BD2524B2D6BF563592F6BC84945306BA63D39316BA33937
346A812628346BA63636366BAD3A39376B943130396BD5534C3B6BC347423C6BB4413D3D6AB03D3B3F6BBB4540406B9A3332416B772425436B711F22
446B7A2024466B631A1D486B761F23496B7F23264A6B7D24264B6B7924254D6A8C2C2D4E6B8F2E2E506B882729516B6F1F21536B7D2326546B8A2A2B
556A8F2A2C576BAE3A39596BC444425A6BA036355B6BB13C3A5C6B9F35345E6B7E2728606BAA3A38616BB7413E626BA53A38646BCC4C47666AB94540
666BC64844686BE0554F6A6BE761556A6BE761556C6BCA52496D6BD0554C6F6BDE5D52706BC75148726BE7715E736BF77B65756BD26454766BE06255
786BC86151796BB753477B6BAB413C7C6BBC46417D6BD4514A7F6BBF4943806BC94D46826BF5695C836BE46C5B846AA8473F866BB95247876BB75246
886BCE5F518A6BD06E598C6BD683658D6BCB7B5F8F6BCD8363906AFFAE81926BF69D77936BE89671946BBB7559966BD87960976ACB765C996AE07D63
9A6BE280659C6BB65C4C9D6AD5735C9E6ABF6954A06BCA6754A16BAB4A41A26BD16655A46BE46356A56BD1554CA76BD04E48A86BCD534AAA6BD45A4F
AB6BC85D4EAC6BB35648AE6BAE5345AF6BC36652B16BBC594BB26AA45143B46BC46653B56BAC5747B66AAE5345B86AA84D42B96B96493DBA6B95473B
BC6BAA5F4BBE6AA5614BBF6BAC5A49C16BB4634FC26BBD6A54C36BBB6551C46BB65E4CC66BAE5848C76BAD5748C96B8E4C3DCA6BA2473DCC6B8E3C35
CD6BB04E43CF6B7E2A29D06B641F20D26B6F2725D36B88322FD46B86322FD66A903A34D76B8E3C35D86B85342FDA6B7F352FDB6B80322DDD6B7F312D
DE6B8D4037DF6B7A362FE16B7F3931E36B7C322DE46B7E3730E66B74362EE66B74362EE86B6F302AEA6B5D2622EB6B5B2521ED6B4B1D1BEE6B4F201D
EF6B481B19F16B54231FF26B49201CF36B4E221DF56A4A1C1AF76B2C0D0EF86B310F0FF96B391313FB6B301010FC6B421817FD6B381413FF6B421A17
006CB44F45016CB75146036CCE594E056CC65A4D066CD05C50076CD55F52096DA43F3A0A6CAA433D0B6CB745400D6CBC4D450F6C87302E106C7E2A2A
116CA53B38126CC94E47146CDB5C51156CBC4842176CD6564D196CB2443E1A6CB5433F1B6CB0403C1C6CC349441E6CE1544E1F6CCD534A216DCB5249
226CDB584F246CDA574E256CDE6154266CD96053286CDD6B59296DD765552A6CF57A652C6CBA4C442E6CBB46412F6CD7524B316CB3403D316CB3403D
336C9E3534356DB23E3B376CB43F3C386CCA4A45396CD2524B3B6CC549443B6CC549443D6CD64D493E6CD04B47406D922E2F426C8F2C2D436D752023
456D802226466D8B272A476D7F2226486D7922254A6C9D31324C6C8328294D6C8B2C2C4F6C852628506C721F22516D6E1D20536C6F1F21546C7A2426
566CA13635576C9E3333586CA739375A6DD24C485B6CBA433F5D6CA133345E6C8C2B2C606CA93A38616CE05D52626CE35C52636CC74945656DC14742
666CA53B38686DCA4B46696CD7524C6B6CEF64586C6CD0524A6E6CD6544C6F6CD45D51706DC84B45726CFA6E5F736CE96759756CBE584B766DDF6757
786CD96556796CCE574C7A6CB84D447C6CBB46417D6CC74E477F6CC94F47806CD0564C826CF5695C836CE6695A846CE56E5C866CD95D51886CB35246
896CE876608A6CCF65548B6CF28C6D8D6CCC84638F6DC78061906CE28E6C916CD88265936DD27F62946CDA8667966CD6765E976DBD5C4D996DC66D57
9A6CB864509B6DAC634E9C6CA655459E6CC56E579F6DC65D4EA16DB55045A36CD56957A46CD15D50A66CC64E47A76DAF423DA86CD2534BAA6CC9564B
AB6CE56959AD6CC06652AD6CC06652AF6C9D493EB16CBB5B4CB26D9F5343B36DBD6451B56CC16451B66CBB5F4EB86CA3483EB96CB65A4BBB6CC26C56
BC6CBA6A53BD6CA35E49BF6DBE7158C06C984F40C16DA65244C36CB2624EC56C8F483BC66CA55646C76CB65648C96D924038CB6C953834CC6C9B3B36
CD6C993C36CF6C5C1C1DD06C792A29D16C692423D36C85302DD46C8A3330D66C924037D76C8E3C35D96C80362FDA6C8C3A33DB6C82312DDC6C792E2A
DF6C8E3D35E06C853C33E16C73352DE26D7E3931E46D7D3E33E56C793B31E76C6D342CE86C652824EA6C602B25EB6D58221FEC6C58221FEE6D501F1C
EF6D431A18F16C4A1F1BF26C4C231EF46C3A1514F56C351211F66C300F0FF76D2B0D0DFA6C4B1C1AFB6D371212FC6C300F10FE6D391614FF6C3F1816
006DAD4B42026EC3574B036ECA564C046DB85046056ECF5C50076DD25D50096EAC423D0A6E87312E0B6E993A360D6EB646400F6EB648410F6DCC524A
116DD05049136DCE524A146DD0524A166DCE544B176DC44D46186EDA5C511A6DAC403C1B6DC047421C6DC749451E6EE456501F6EE85851216EC34C45
226DF06258246ED75D51256EE06858276DD26253286DE36C5A296DD765552B6ED95C512C6EED715F2E6DD4564D2F6DC24B45306EDF564F326ECB4B46
346DA43836356DB23E3B366DBA4440386EBA433F396EB6413D3A6E9D35343C6EBA423F3D6EAA3B393F6EAB3335406EA13132416E842628436E701E21
456E711E21456D802226476E88272A496D8627294A6E8B282B4C6EA733344D6D87282A4E6D712223506E892629516D6E1D20526D7D2426546E9B2F31
566ECE4644576D9B3433586ECE4C475A6ED7504A5B6EB7423E5D6EAD3D3A5E6D7324245F6E9C3132616E983131636E9E3433646EBE4541656EAD3B39
666DC44943686EBB4540696EC448436B6DE95A526C6DE0564F6E6DD55C506F6ED7534C706EB94741726ECE554C746EFD7E68756EE36F5C766DDF6757
786ED15D50796DCD63527A6EB54F447C6EC650477E6EC552497F6DB74741806EBA4540816EEF5953836EC74C46846ED8564E866DCC5B4E876DB25045
896EC760508A6ED76A588B6DFB91718D6EFFA9808F6EBC7459906EC87A5E916EC26F57936EC9755B946EB1654F966ED76957976EC56150986EC26150
9A6ED0775D9B6ED680639D6EA8604B9E6E9D4F41A06EA7483FA16EA7493FA36EAD5446A46DCB594DA56ECD584DA76EB84640A86DCA554BAA6EAC4E43
AB6EEB695AAD6ECA6352AE6EDC775FAF6EB75E4DB16DAD5747B26EA95A48B36EB25949B56EC26954B66EB9624FB86EC66D57B96EA25746BB6DB0644E
BC6EBB6852BD6EB25D4BBF6EA95D4AC06DBA6E55C16EB05D4BC36EB85F4DC56EBD614FC66EB25145C76EB65045C86DB75A4BCB6E8C3330CC6D903531
CD6E8C322FCE6E6A2423D06E87312ED16E742B28D26E5F1E1FD56E8D4137D66D924339D76D97463BD86D853731DA6E853A32DC6E8C3C34DC6E8C3C34
DE6E8E3A34E06E8F3D35E16D8A3D35E26E813E34E46D7D3E33E56D75382FE76E682B26E86E5F2B25EA6E5E2622EB6E612B25ED6D572420EE6E501F1C
F06E471B19F16E4F211DF26E4E231EF36E461C19F56E310F10F76D2B0D0DF86E2A0C0DF96E2E0E0EFB6D371212FC6E320F10FE6E411917FF6E421A18
006FA94D42016FAF4E44036FD1574E046FD86A58056FD65B50086FA03C38096FB447400A6FAE423D0B6FBE49430D6FBB4E450E6FC16552106FBD4B44
116FB95247136FCF5E50146FCA544B156FD95F52176FD5574E186FBE4F461A6FC44C461B6FCE554C1C6FD2514A1E70B1413D1F6FCC4B46216FEC5852
226FE65851246FF97060256FFC7462276FEA5A52286FEA5952296FFF72632B6FFA75632D6FE058502D6FE058502F6FD25049316FC64E46326FB94540
336FBF4742356FAE403C366FC34441376FB9413E396F9B33323B70902E2E3C707E25273D6F7122233F6F822729406F802326416F7C2124436F7F2326
446F762124466F7E2225476F8D282B496F8A2A2B4A6F8427294B6F8426284D6F8727294E6FA935364F6F7A2626516F8F282B536F982D2F546F7C2527
566FA43434576FB73F3D596FB8433F5A6FED5F565B6FE458515D6F812A2A5E6F7E2828606F932F2F616FAB3C39636F822728646F982E30656FBF4440
666FD44E49686FBD4541696FB03F3C6B6FDD524C6C6FE2544E6E6FD6524B6F6FD7504A706FC64B45726FC15A4C736FD15D50756FD261527670CE5C4F
786FDE62547970D05E517B6FD75D517C6FC9564B7E6FD05C507F70B24A41806FB1413D816FE3544E836FE55D53856FE96558866FDD6355876FC76151
896FAA51448A6FC860508B6FC95F508D6FF891718E6FF79975906FD77F62926FCE785E936FD57A60956FCA6553966FC5584C976FBD5F4E986FD3715A
9A6FE082659C6FCF795E9D6FCB725A9E70C36753A06F9F4A3EA16FA34C40A270BE6B54A46FD16353A56FCC5B4EA76FAA423CA86FD76153AA6FA94A40
AB6FCE5B4FAC70B14840AE70B9614FB06FCE6855B16FDE765FB26FC76E57B36F8D4C3DB56FB7634FB76FD16856B76FD16856B96FCE6F59BB6FBD6853
BC6FB86752BD6FAD6750BF6FA05C48C06FA65746C26FB4604DC36FB05F4CC46FB05648C66FB44941C86FA7443DC96FB14840CA6F953934CC6F963633
CD6F903330CE7058181AD06FA13D38D26F662020D3708C3431D46F9B473CD66F8F4338D76F9C423AD96F8A3B33DA6F883D34DB6F813B32DD6F803730
DE70722927E06F953A35E16FA0443CE36F78352EE46F7F3830E66F7C332EE76F73322CE86F813D33EA6F692F28EB6F683029ED6F5A2320EE6F5A2320
F06F4B1E1BF1704B211DF26F481D1AF470310F0FF56F311010F76F280C0DF86F290C0DF96F2C0D0EFB6F361111FC6F2E0E0FFE6F4D201CFF6F562420
0070D766560271C6564B0371BC53480470D66A580671B048410770B6494209719E39360A719635330C71E058500D70DB65560E70BE61501070C55C4E
1171E069591270D0544B1470E56A5A1670D1564D1670D1564D1870C5574B1970BD4E451B71E6695A1D70BC47421E70B1413D2071C447432171B7423E
2271E0544E2471CC4C462571F05C542671B8433F2870E0554E2970F8685C2B70BE44402C70962F302E71B7433F2F71F158533070B4403D3170CB4B46
3471E85D543571CC4E483670BE47423870A93A383971B63C3B3A71962F303C7186292A3D718727293E708428294070862729427078202443707A2024
4470781F2346716D1C20477186232749708425284A717624254C718326284D718D2B2C4E718A272A50717E23265171982E2F53708E2A2C5471932E2F
5671AE3C3A5771B9423F5871E859525A70D75D515B71DF574F5D71C648445E71B03C3A6071A636366171BD42406271B53C3B6471CC49456570942B2D
6771942E2F68719934326971B13C3A6B70C245426D71A034346E70CA4A456F71D14D487071EF5F557271E65F547371DA62547571CB5E507671CB5E50
7771FA81697970D05E517B71CE5A4E7C70BF54497D70D45C507E71D2584E8070AE413C8171BE4B448370F76A5C8570EA6C5B8671E067588871E27861
8971D9705B8B70EC6E5D8C71E967598D71DD64558E71FE826A9070CD6E589171DE765F9370C86F589471D5725B9670C0584B9771BB5C4C9871CA6754
9A70BA65519B71D8755E9D70C36F579E71BA5D4DA071D96B58A171D06B57A270BE6B54A471B14E43A571B95247A771AE4E43A871BF5449A971B45045
AB71AB5546AD71CB5B4EAE70B9614FAF71BA6A53B170AE5A49B270CB755CB370C26F57B571AB5B49B671AC5848B871AA5245B970B8614EBB71BB6652
BC71AB604CBE71AF5C4ABF71B45749C170B06750C271904F3FC371A15042C471C56C56C67196443AC870A2433CC970BD4C44CB7086312ECC7154181A
CD71521618CF708A3330D070792928D2719F3B37D371852E2CD471A4443CD57092463AD771903B34D871914037DA71963D36DB70903F37DD7084342F
DF70772C29E0707A2D2AE171742B28E37079362EE37079362EE671823B33E671823B33E9706D2E29EA7170342CEB71672E28EC715E2521ED715D2622
EF704E1E1CF1704B211DF271391313F470310F0FF5712C0C0DF6702B0C0DF871290C0DFA712B0E0EFB712F0E0FFC71290D0DFD71311010FF71512620
0072B750460172A6453E0372D361530472E06C5A0672C150470772C44D460872A53E3A0A72AB403C0C72CA4B460D72FF6F610F72DF65561072FB6259
1172F676631372DC564E1472E561551572D85B501672ED66591972DF6A591A72DF66571B72D65E511D72BC48421E72B845401F72CE4C472172CA4B46
2272D4504A2472C54A442572EB59522672CD4D472872BA3F3D2A72A536352B729D33332C72902C2D2E72AB36362F729E32333172C847443272F96259
3372DB534D3472D24D483672A837373772BB433F39729D32323B72DE4E4B3C72B43D3C3D7291282C3E728925294072721E214272741E2243726A1B1F
4472761E224672721E214872952A2D4972962B2E4A728D2A2C4B728C2A2C4D727222234F7288282A50727D232651727B23255372A834355472A83937
5572A337365772C146425872DD554E5A72C750485B72CB4D475D72B945405E72AD3E3B6072912C2D6172A034346372A938376472BF43406572C94844
6772C34542687298303069729F33336B729A31316C7287292A6E72892B2B7072DF524D7072DF524D7272DB554D7472F2685B7472F2685B7672E76F5D
7872DB67577972E46E5C7B72B656487C72C55F4F7D72BE4F467F72D1534B8072CB4C468172DC5B518372E96A5A8572D269568672F67F688772E9705D
8872D769578B72CD554B8C72A83A388D72EF6A5B8F72B75A4A8F72B75A4A9172F57D669372D46E599472D469579672DA6F5B9772B152459972C76C56
9A72D06E599C72EA8E6D9D72CC715A9E72C06250A072CD6051A172BF6451A372CF6353A472CB6051A572C56150A7729F4A3EA872A1463DAA72C3564A
AB72B15748AC72DB6958AE72BB5D4DAF72BC6551B172C66A55B272D1745CB372D17B60B572A9614CB7728F483BB8728B4438B972993D37BB72C16B55
BC72C26451BE72AE5D4ABF72A14C40C072C1604FC272AE5E4BC372A75244C472B65F4DC6729A423AC772AE5044C972752A28CA725A1A1CCC72662021
CD7252191ACF729A3935D072943833D272983935D272983935D5729F483ED672A1483ED7728F3933D8729B4139DA72A23F39DB72963934DD725D2220
DE727B2E2AE072692724E1727A2E2BE3727F332EE4727D342EE572833F35E7727B352EE87273312BEA7274332CEB72672C27EC725F2924EE725D2521
EF7253221EF1724C1D1AF272331111F4722F0F0FF572280B0CF7722A0C0DF8722C0D0EF9722D0D0EFB722F0F0FFC722F0F0FFD72341111FF72552922
0073A1473E0173A5473E0374BE564A0573C34E460674D3534C07749E3B3709748E312F0A73892D2D0B749431300D73E15E530E73ED75610F74D7524C
1273E95A521373C34C451473CE51491573CC564C1773D96C591873EC79631A74F07F671B73E66E5C1D74F361571E73C94E471F73C74B452173DB534D
2273E561552373CD554C2574D1524A2774D34F492873A234342A738F2C2D2B73BB3F3E2C73972F302D738E292C2F74AA3D3A3073A737373273B13F3C
3374B6403D3473E058503673BC423F3873E4554F3973E3554F3A74CA4A453B73BE46413D738227293E74CD4B4641736F1F2142738625284373852528
44738023274674B33D3B48738122264874E4534E4A73A434344B74C949454D739B31314F748C2A2C4F737422245273902E2E5373B13C3A5473E85650
5673B8403D5773DD524C5873D8524B5A73C04B445B73B7443F5C73B845405E73AF3E3B60747F282961738626296373A035346474AA3E3A6574B0403C
6774C147426873AF3E3B69739533316B74AD3E3B6C73902D2E6E74A639376F7385272971749930307273CE4C477374BB423F7573F3705F7674DC6154
7873D0554C7973E567587A73E8725E7C74CF61527D73B951467F74C8564B8074C853498273E95F558374D962548473F0715F8673DB755E8774D56D59
8973D260528A73C0584B8C73AD3D3A8D74E25F548E73CB66549073A44D419174AB4C429373EE78629573DA5E529573DA5E529774CC61529873B45648
9A73CE67559C73C572599D73C66D569E73D26A57A074CC6855A174BF6250A273AF5748A473D76C59A673AB5647A773B65D4CA873AA5747A9739C493E
AB74E06B59AC73B95649AD73D66A58AF74D6755DB1739D5745B273D1765DB473BD7057B573C9725AB674B6604EB874B2634EBA73AE5446BB749F5645
BC749E5544BE74D26F5ABF749D4D40C173C26452C273B25A4AC374A75746C5749F4A3FC673904439C774914138C974571A1BCB73682021CC744A1416
CD73782626CF749B3935D0738B3430D174933733D373923A34D473A6493FD6749D3A36D774913532D873A23D38DA7382312DDB747D2F2CDD73883430
DE748E3B34E0736D2926E1737D302CE274732E29E473863731E573823C33E773762E2AE974742E2AE974742E2AEB746E352CEC746F332BEE735C2622
F073511F1CF1733B1514F273361212F474371312F573290C0DF673260B0CF8742E0E0EF9742C0D0EFB73290D0DFC73300F0FFD732C0E0EFF73572621
0075CA64530175B14A420375C75A4D0474BF53480575B4484108758A2D2D09758D302F0A757D28280B757A26270D74F5655A0E75D14F491075C54944
1175E4564F1375CC4C471475E659511675F375621775D26C581874D1715A1A75EB76611B75CC63521C75EA6F5E1E74E457502074BF48422175F16A5C
2375D7594F2475DD564E2574D1524A2675D65A4F2875AD3E3B2975C146422B75A536362C74B4403D2D74B03E3B2F75D1514A3175FE635A3275FF6C60
3375D1514A3575F05D553675CA50483875C147423975C54A443B74BA44403C75BD45413E75BD45413F75CA4B464075DB504B4175B03F3C4375A03735
4475C544424675BF45414774CF4B474875E1514C4A75FF69614B75F55E564D75B03D3B4F75A5363550759D343351758E2E2E5374C847445475B8413E
5575CD49455774B83E3D5875D648465A75F25D555B75F05F565C75B4443F5E749835335F75B03F3C6175B23F3C6274A038366375D44D486575CD4C47
6775DB534C6875DC524C6975C54A446B75C046426C75CC4B466D75BF45416F75B2413D7075AD3E3B72758E2C2D7375A031327474D050497775BB4C44
7875BA51467975CF594E7B75EF6A5B7C74CF61527E75B550457F74C8564B8075D65F528175DA62548375EF73608475EB6E5D8675E068588875C2564A
8875C2564A8A75D764558C75BF4E468D75FA6E5F8F75E87D649075CB65539175B7594A9375E463569475CE4F489675C04E469775D964559875CD6855
9975B75A4A9B75D56D599D75DC705B9E75D369579F75D56B58A175D06A56A375B15B4AA475BC614FA574D9725CA675CB6C57A875A85D4AAA7599493D
AB75B05044AC75C46251AE75D1765DAF75CD765CB174B46952B275B66550B375C86F58B575B56550B674B6604EB875D6785FB975D6745DBB75AD604C
BC75AD614CBD75BA6651BF75B25648C075B45B4BC275B1614DC374A75746C475B86450C675AA5043C775A04C40C975501919CA755C1B1DCC7559181B
CD75571A1BCE756B2122D0756D2424D175943633D374A2443CD475AA463ED67584312DD7757F2D2BD875732927DA748F3632DB758E3632DD75873A33
DE7581352FE075973C36E175893933E2757D322DE4757E362FE57582322EE7757A312CE975612522EA7572302AEB757A3830EC756C2E28EE75632824
F0754F1D1BF1743D1514F275441917F375441918F575411716F7752C0D0EF8742E0E0EF9742C0D0EFB742A0D0DFC752C0E0EFE75421917FF74552520
0076C45B4E01769D3F3A0376B14E440576AC463F0676B4474107769E393609768A2D2D0A767826260C769230300D76CE4D480E76A33C3810778F2F2F
11769C33331276B13F3C1476D1514A1676DD65561777D15C501876C7584C1976E167581B76E36A5A1C76EE705E1E76F86F601F76F26C5D2176FD6D5F
2276F162572476DB534D2576FF655B2676D4514A2876B3413D2977C64A452A76BA433F2D76E4564F2E76EE5D542F76CC51493077C54B453276FD665B
3377DE554E3576E458513676FB60583776C148433976E1564F3B76C44A443B76C44A443D77DF524D3F76E3564F4076C145414277B1403C4377BA423F
4577C044414676A234344876B43D3B4876B43D3B4A76E6504D4C76B73F3D4D76A837374E77D8534C5076AD3D3A51769432315276A136355476953332
55769C34335776AB3C395976E5544F5A76D44F495B76D44F4A5D76A73D395E77A53C385F76BD44406176C748446276CD4A466376C146426576DC534D
6776CE50496877D8554D6976CA4D476B76C74D466D76D24F496D77F763596F76D7504A7176D34D487277AA3C3974768328297577A837377677A43836
7877CB584D7977CB52497A76C54E477C77D0584D7D76C054497F76B84A438176CB5B4E8176CB5B4E8376EF6E5E8576E86E5C8676CD594E8776E05950
8977CC5B4E8B77C95D4F8B76CD5E508D77C65C4E8E76EB6E5D9076DE6C5A9176D768579376BC46419476BC423F9676BC50469776D55F529976B2614E
9A77AE5A499C76BA614F9D76C55D4E9F76CE6554A076C86A55A176C26552A376D1735BA476D77A60A576D3795FA776BB6853A876BE6752A976AD5E4B
AB76994A3DAC76AA5446AE77BE5F4EAF77B55849B176BB6852B277BD6B54B476C4775BB576C37259B676B46450B876C76452BA76C76B55BB76A25B48
BC77A25B48BE76B05D4BBF76AA5445C176B85F4DC276B0624DC376C4745AC476BF6551C676A54A40C776943F37C976702525CA76661F20CB76521719
CD76571A1BCE766D2122D076621E1FD176702525D3768F3632D477943633D67687312ED7766C2625D8766C2524DA767D2E2BDB76953934DD76893E35
DE7678382FE07684342FE17783352FE276883731E47685342FE6766F2A27E7766C2B27E876742F2AE9766B2B26EB7674332CEC7671312BEE76551F1D
EF77501D1BF176331010F2763C1614F4774A1D1AF5773D1615F676290C0DF876280C0CF977290C0DFB762D0E0EFC76311010FE773A1614FF773F1816
0078C25B4D0278A2423C0378C9544B0477D45A4F06789B39360778842C2C08777727270A787726270B78A43C390D77BE48420E7780282910788C2F2E
11779632311278CE4E481478C048431578AE403C1778D45E511877CE594D1A78BE49431B77E868591D78DF6D5A1E78CC5C4F1F78D6584E2177F96359
2277E25A512477E0544E2578E1544E2778DE534D2877C448432977C64A452B78C84B462C77D14F492D78CF4F482F78D3554C3078C049433277D14F49
3378A43C383578D6554D3677C049433777C94C463978E1534E3A78D7514B3B77DE544D3D78BC43403F78C848444078BE45414177D84E494377BA423F
4578C849444578C849444878C44D464977C849444A78F15D554B78E65B524D78DC534D4F77F15D555077E75A525177B7443F5277D24F495477C24843
5677AC3E3A5778C348435878AD3F3B5977CB49455B78BE46415D77CD4C475E78B3413D5F78A039366077B53F3D6278D04C476378D64F4A6577E2554F
6778D5594F6878C9534A6A78D4534B6B78DA524C6D78DE554E6E78ED61566F78CF524A7178C047427278CF4E487377B1403C7578B63D3C7677A43836
7878B7433F7977CB52497B78DC5E527C77D0584D7D77C9594D7F77B852478078D35A4F8277CB594D8377F0685A8478E464568677C4554A8778CB4D47
8977CC5B4E8A78FC81698C78FF8A708D78D66A578E78C14F469078B74F459177DA68579377A53C389578B3403D9677C95B4E9778B5594A9978DD715C
9A78D3745C9C78B8614E9C78B8614E9E77D26756A077D56E5AA178C86A55A378E08065A378E08065A577D1735BA678E18969A878D5715BA977BE6551
AB77BE5F4EAC779A4B3EAE78A75244AF77B55849B078B9634FB278C26D56B377C16F57B578DC8969B677CE715AB778C36351BA78FB9473BB78B46E54
BC788D5A44BE78AF634EBF789F5343C177A75947C278A25D49C378B26851C578C86251C678BD4D45C8789D3835C978742625CB78631D1FCC78692121
CD785D1C1DCF78672020D0787D2B2AD17889312FD37880302CD477943633D677822F2CD77888302ED978662021DA78712826DC788E3B34DC788E3B34
DE789F453CE07879322CE1787E3730E378873932E478792E2AE6786D2A27E7787E362FE87882322EE9787B302CEB77722E29ED77602723EE78431616
EF784B1A19F178471918F2773B1514F378421A17F5773D1615F6782B0D0DF878270B0CF9782B0D0DFB78290C0DFD782A0D0EFD782A0D0EFF773F1816
0079C861510179A3433C037AB24A420479C55B4D06798A333007797E2B2A08798C312F0A79AA3F3B0B799334320D79CF4E480E79AA3D3A10798D2F2E
1179B844401379C94E471479BE4A431579C64F471779EA6C5C1879D15B4F1979CC524A1B79DD574F1D79EC6F5D1E79E268581F79A3453D2179B34640
2279D6504A2479CF4D482579D14D482779B23E3C2879C347432979EE59532B7ABC45402C79E556502D79C34B452F79E35F543079DE574F3179E85A52
3379BF49433579E75B523679C54A443879AE3F3B397AA739373B79892E2D3C79A234343D79892C2C3E79872A2B4079AD383841799C323243798D2C2D
44799E313245799C34334779CD4B464979AD413C4A79CF50494B79E6564F4D79D4504A4E79ED60565079F7645A5179F35F565379D5554C5479EB6056
5579E65D535679FB685C5879E5554F5979CE4B475B79AC3E3B5D79D04D485E79B2403C5F79B13F3C6179AF403C6279C548446379C248436579BB4741
6779EA67596879DC5D526979E35A516B79D9534C6D79DE534D6D7AC64E476F79D5544C7179C54A457279D34E497479D34E497579E656507679BF4340
7879882B2C7979A338367A79C949457C79E761567D79F072607F79AE4A418079B54B428179C4564A8379D05F518579F66F5F8679B647408779D14F49
8979D65F528A79D767568B79D36D598D79FE7C678F79AB4B419079B051459179CD60519379C4544995797D2B2A9679D2584E9779E769599979A95445
9979A954459B79EB8D6D9D79C45C4E9E79D36E59A079C86251A179B05C4BA379D88164A479E08B6AA679F29170A779D2795FA879C76B56AA79A55846
AB799C4E40AD79DB715CAE79C66352B079C26A54B079C26A54B279D47C60B479CC7059B579EA886AB679D1725BB779B55F4DB979C66C56BB79D28264
BC79CE8A67BE79AC674FBF799D5644C079A05545C279AD654FC379B46851C579B75247C679A63E39C779C84E47C9797B2928CA797E2728CC796C2021
CD79681F20CF7987312ED079923833D179903D36D379923733D4796F2625D6798E3431D779672322D9795B1C1DDA79631F1FDC79903833DD79914138
DE798E4037DF798D3E36E179863F35E2797C3730E4797E302CE5796B2624E779752E2AE8796B2925EA79782F2AEB797A2E2AEC794E1B1AEE79491918
EF793C1414F179481A19F379552420F379552420F579371413F679240B0BF879270B0CFA79270C0CFB79280C0DFC792B0D0EFE79301110FF793F1816
007BD06354017B963C37037AB24A42047ACF6454057BB94742087A852D2C097BBD4B440A7AB1443F0B7BB1433E0C7AC84C460F7B953633107BB74841
117BCF5D50127BD66A58147ACE5E50167BC74F47167BC74F47187ACE584D1A7BBB47421B7AF9645A1D7ACB554B1E7BCB5B4E1F7BD66A58217BF26D5D
227BB64640247BD24D48257AB2413D267BB2403C277BBF4340297BC449442A7AD5504A2C7BD5504A2D7ADE554E2F7BD85C51317ADF554E327AE75851
337BE2534D357B953231367B772325377B87292A397B952E2F3B7BBB44403C7BCD4C463D7ABC3F3E3E7ACC4945407ABA413E417BCB4845437BBA433F
457BD94F4A467BCF4B46477AA43836497AAC3F3B4A7BE4554F4C7AD34E494D7ADE544E4E7BB9433F4F7BD34C48517BDE534D537ADE5A50547AF66359
557BC94B46577BFF625A587BDA554D5A7BF35F565B7BC34B455C7AD74F4A5E7AC247425F7BC24742617AA83E3A627BBE4742637BD5504A657BD95E52
667ADE5D52687BDC5A50697BC54A456B7BD2514A6C7AD1504A6E7BD663546F7AC84D47717BC65B4D727ACD4E47737BE0574F757BDD6456767ABD4742
787B8C2E2E797B822B2A7A7B842C2B7C7AF05C547E7BDF5E537F7BC3564A807ADA5E52827BF27964837ADA6F5B857AE76759867BC8594D887AE96759
897BD465558B7AC768548B7BCA6E588D7AFB7E678E7AE96E5D907BC86553917BC36050927BC15E4E947AB24A42967AA53C38977AD05C4F997ACE6B57
9A7AC36D569B7ADF7A619C7BE37A629E7ADC6D5AA07BD36E59A17ACE715AA27AC67159A47BDA8968A57BD48364A77AD57F62A87ABE6652AA7BD4785F
AB7AA65445AD7BBE594BAE7BE07A61AF7BB86952B17BDE7961B27BD2765DB47BB96752B57AC36E57B67AAE5C4AB87ABD6652B97AB56550BA7AC26853
BC7ACE8464BE7BB66852BF7ABB624FC07BB86551C27B9F5D48C37BA85E4AC57AB85649C67AA9413BC77B88332FC97AA83B39CA7B631A1DCC7A772526
CD7A691F21CF7A963834D07A923733D17BAC443ED27B933D36D47A6B2323D67B792C29D77B832F2CD97A632020DA7A5B1C1DDB7B672222DD7A96433A
DE7B993D37DF7B833731E17B8D3B34E37B78342DE47A81312DE67B642422E77A7E352FE87B78312BE97B702B27EB7A632221EC7A581F1EEE7B5A201F
EF7B58211FF07A491B19F27B4F211DF47A501F1DF57B391514F77A270B0CF87B280C0CF97B240B0BFB7B290D0DFC7A290D0DFD7A2A0D0EFF7B3D1716
007CC45D4F017C9B4039037CAF4941047CD36756057CBA4943077CA43C39097CCE524A0A7CAF433E0C7CB2443F0D7CA83F3A0E7CBE4842107CD56A57
117CF67060127CFF806C147CF87161157CD66F5A167CD85F52187CCE4F481A7CDA524C1B7CB0453E1C7CD2534B1E7CDA6455207CC55C4E217CCB544B
227CDC5E52247CC24843257CA83535267C952A2D287CA83937297CE5524E2B7CD7504A2C7CC248432E7CF159532F7CE1544E307CBC4540327CE75650
347CAC3A39347CAC3A39367C9E3434377CC24441397CAD3D3A3A7CBB423F3C7CC849443D7CBF43403F7CC54843407CB8433F417CCF4C47437CD34D48
447CC04441467CC74844477CDC524C487CCB4A454A7CCF4B464B7CEF59524D7CD34E494E7CA03A37507CE2544E517CCD4D47537CD6504A547CC24943
567CBB4440577CCC4B46587CEE5A535A7CDE5B515B7CE160545D7CBC48425E7CC44B45607CD6504A617CE2564F627CBD4742647CD5504A657CD9524C
667CD1504A687CAE453E697CC451486B7CCE584D6C7CD160526D7CC35B4D6F7CD66656717CD75F52727CEF715F747CE66055757CF17562767CCC594D
787CE25C52797C9533317A7C842A2A7C7CCB4B467D7CD2554C7F7CC45A4D807CD96C59827CED7E65837CE88367847CD4725B867CC25D4E887CBD574A
897CDD705C8A7CD5745D8B7CD87A608D7CAC56478F7CF87F68907CF97E67917CDC705C937CC15B4C947CB65447957CBF4B44977CAA433D987CD86354
9A7CC26D569B7CAD5F4B9D7CD3745C9E7CC971599F7CC0614FA17CD8765EA37CF09471A37CF09471A57CD78465A77CE98D6DA87CE68B6BA97CE18D6C
AB7CCE745BAD7CCB6553AE7CC46552AF7CD2735CB17CB05C4BB27CEB8568B37CDE7C62B57CC16250B77CC86352B87CAE5848B97CC26B55BB7CD8775F
BC7CC56C56BE7CC66D57BF7CB86852C17CCD7B5FC27CBC6D55C37C9C5443C57CAE5647C67CAB5847C77C9D3F39C97C762827CA7C551719CB7C691F21
CD7C7E2829CF7C712524D07C6E2524D17C923632D37C8D3732D47C702826D67C702726D77C8A3430D87C682322DA7C682222DB7C702524DD7C742827
DE7C903A34E07C83322EE17C82332EE37C8F4238E47C853A32E57C7D312CE77C6E2826E87C5F2120E97C6A2724EB7C602220EC7C6B2725EE7C652623
EF7C662724F17C50211EF37C481C1AF47C481C1AF57C451A18F77C290D0DF87C230A0BFA7C2E0F0FFB7C391413FC7C2B0E0EFE7C2A0E0EFF7C381413
007DC45E4F017EAD4640037EC7554B047DD46354067DA03A37077DC24A44087DB246400A7DB1453F0B7DA8403B0D7ED5584E0E7EDB584F0F7DCF5E50
117DF46C5D127DF26559147EE66055157EEC6558177ED5554D187DF05D551A7DA83F3A1B7DEC5B531D7DCD5D4F1E7DD562531F7DD66354217ECA574C
227EDC554E247DB94440257E8F312F267D7D2125287D942D2F297DCD48452B7DCC47442C7DA537362D7EA73B382F7DEE5C54307EF05A53317EEB5751
347D842A2A357D902D2D367DAC3838387E922B2D397D89292B3A7D7E25273C7DAB36373D7DB8403D3F7DA53B38407E9F3735427DD24E48437DBD4541
457DD04E48467EC34843477DE55650497ECE4C474A7ED14C474C7DDA514B4D7DE4554F4E7DF05E55507DC74944517DC24A44527DDF544D547DC34A44
567DB7413E577EC14642587DC749445A7DE1564F5B7DDF554E5D7DF2695B5E7EF25D555F7ED5564D617ED8524C637DD4504A647DD4504A657DE35951
677DD85F52687EE06B5A6A7DC6594D6A7EC964526C7EE369596E7DDC6D5A6F7DD86F5A717DEE7661727EE5735E737DF77663757EE5705D777DE26456
787DF36E5E797DB846417A7D9D37357C7EAE423D7D7DEA5F557F7DC45F4F807DDC6656827DE0755F837EE97962857DD06956867DDD755E877ECD6855
897DE5755F8A7DE37A628B7DC872598D7DC066528F7DC76653907DD86B58917DE8745F937DC55349957EC3584B967DCB4E47977DB04B42997DD5715B
997DD5715B9C7DC669559D7DCD6B579E7DD979609F7DC26D56A17DD4755DA27ECE775DA47DC97B5FA57DE18F6CA77DD98A68A87DD58364A97DDC7E63
AB7DBF7258AC7DC07057AE7DC26552B07ED47B60B17DAB624DB27EBB6C54B47DC56351B57ECC6855B77DC65B4DB87EDB745DB97DB15A4ABB7DE97862
BC7DB4614EBE7EBB5E4DBF7DBF6E56C07DB46650C17DB86D54C37EB0634EC47DA05142C67EB65D4CC77D9A463CC97D9E3A36CA7D591A1CCC7E6F2022
CD7D7C2727CE7D7F2A29D07D6A2121D17D7C2928D37E7A2727D47E8A322FD67D772927D77D6D2624D87E772928DA7E792A28DB7E662121DD7D6C2624
DE7D86312EE07E7B2E2AE17D7B2C2AE37D81352FE47D843731E57D893A33E77D7C2E2BE87D581F1EE97D5A201EEB7E5D2120ED7D702B27EE7D6A2825
EF7D57231FF17D5B2A24F27E632C26F37D50211DF57D451B18F67E331111F87D280D0DFA7D321111FB7D3E1716FC7E301110FE7D2B0F0FFF7D371513
007FC2564B027EA6423C037FC85C4E047FD66053067FB54841077FC24D46087EC14D460A7FC04B440B7FB645400D7FDE5D520E7FED5F56107FDC5C51
117FE85F55127FE05D52147EE66055157FE46155177ED5554D187EDA524C197FCC4A461B7FB0413D1C7FF85F571E7FCE4F491F7FE66055217FE46356
227EDC554E247FE1544E257FE4534E277F832829287F922E2F297FBC423F2B7E8F2A2C2C7F962D2F2D7FA939382F7FBE4641307FAC3D3A327F91282C
337FD24645347FA13534367F842629387F7D2426397F8326283B7F8B2A2B3C7F7421233E7F7E21253F7F771F23407F8B272A427F842327437F822427
457F9A3031467EC34843477FAA3737497F9934324A7FB53D3C4B7F9C35344D7FCB48454F7FD44C48507FCC4845517FBA403E537F9A3332547EE4544F
557F9F3635577F9C3735597FCA49455A7FD74F4A5B7EEB5E555D7FB946415E7EF25D555F7FE3564F607FC34B45627FC45148637FC14D45657FD5534C
667FD15B4F687EE06B5A6A7FE579616B7FD56A576C7FD46A576E7FDA6A586F7FDE705C717FED705E727FE1725D737FE96E5C757FEF7A63777FC56955
787FC86653797FBD604E7B7FA3453C7C7FB14E437E7FCB5A4E7F7FB55648817FD36655827EE46D5B837FDF705C857FF38F6F867FC26753877FCC6E58
897FE8745F8A7FE47D638C7FE581668D7FC772598F7FD46E59907FD16253917FCE6654937FCC6956947FB85C4C967FDA6C59977EBB5649987EC05B4C
9A7FAE4F439B7ECE6A579D7FC461509F7FD2735CA07FC76C56A17FD3795FA37FD58163A37FD58163A67FDF8868A67EC7775CA87FD57A5FAA7FCD765D
AB7FCE765CAD7FD6775EAD7FD6775EAF7EBA6651B17FD2795FB27FCF775DB37FC06B55B57FB85E4DB67FCD6A56B87FC06250BA7FAF5346BB7FC36753
BC7FBD5E4DBE7FD77960BF7EAB624DC17FE38B6AC27FDB8B6AC37F935844C57FAE5E4BC67FB25A4AC77FAA5747C97F9D3B36CA7F903331CC7F55181A
CD7F5E1C1DCF7F702223D07F6E2222D27F691F21D37F722424D47F792727D67F672021D77F812B2AD87F6B2222DA7F7F2F2CDC7F7B2928DD7F943834
DE7F8B3832E07F953D36E17F8B3531E27E722726E47E8E3833E57F84332FE77F7B362FE97F78312CE97F78312CEB7F642522ED7F7B2F2BEE7F5C211F
EF7F74382FF17F6A2D28F27F5F2A24F47F471B19F57F3F1816F77F341211F87F2F1010FA7F391514FB7F3D1615FC7F391514FE7F4C1F1CFF7F391715
0081C55D4F0180A7443D0381CE60510480C4544A0580A8413C0780DD58500880D0534B0A80CD50490C80D0514A0D81DD584F0E80E060541080DD5D52
1181D5554D1380E15A511480E361551580D9554D1780AB413C1980862B2B1A809C34331B80AC403B1D80C74A451E80C449441F80BE47422180E95F55
2280F55D5624819C37352581AC3B392680A33334288083292A2A81912C2D2B807F26272C809D30312D809D33332F80CB4A453080A036353280952E2F
33817B2024358074232436807222233880902C2D3980912D2E3A807926263C807922253E818022263F807E212540808122264280771F234381832729
4580902B2D4580902B2D4880B53E3C4980BF44414A80B8423E4B80C546434D80CC48444E80CA47445080B6413E5280E2544E5281C047425481DA544D
568096323157819E3A365881C148435A80A63C395B80BE47425D80D5524B5E80CE4E485F80CF4D486181D25C4F6280D75D516480F065596580D9594F
6780DC66566881DB68576A80E879626B80F284696C80E177606E80DF6F5C6F80DC745E7180F47B657280EE7B647380F582697580F47D667680F2876B
7880D0735B7981FD99767A81EF866A7C80E06A597D80C65B4E7F80D068568081CF5B4F8280DB6C5A8380EE73608480E776608680DD86678780CC735B
8981E774608A80DF755E8B81E986698D80E982678E81D0785E9080D96B599180B757499280FF7F699580DE62559681D150499780CC61519980D16C58
9A81C0594C9C80BD5B4C9D80BF62509F80E37961A080D5735CA181FA8D6FA381DC7B62A481C17057A680D0775DA780D6775EA981D16C58AA80D3775E
AB81C86D57AD80CF755CAE80CB6F59AF80C9755BB180CE785DB280CC6F58B381D36D59B580C96453B681CB6B56B880C06451B981BF604FBB80BB604E
BC80BC614FBD80B05D4BBF80B36E54C080A1654DC280B66D54C380C6765BC580A75E4AC680994F40C780B25B4AC9809D3C37CA80822E2CCC80672021
CD80691F21CF80601B1DD0815A171AD1804E1517D3807A2526D4806B2222D6816B2222D780732525D880782727DA80732425DB80652121DD81973E37
DE80983A35E0818C3A33E181933C35E2808E3732E480722F2AE58075302BE6818A3832E880833C33EA806F2926EB80622422ED81521C1BEE80772F2B
EF8070332BF1805F2924F280642C26F4804F201DF5803D1615F7803B1514F881441A18FA80461A18FB804B1D1AFC80401A17FD803F1816FF803B1816
0082CA615202819538350382DD65570481DD5C520582B648410782CA524A0982CF514A0A82C54C460B81D4524B0C82C44D460E81F16A5C1081E16456
1182DE59501281E565571482E85E541682DA564E1781D8534C1882B1423D1A82AD39381B829832311C81C84A451E81C94B461F82C549442182CF4A46
2282D34E492482DF514C25829C333327827F23262882962D2F2981A538372B818025272C828125272D82942E2F2F8196323130817A27273281852729
3482A830333581932D2E36827422243882932D2E3981A435353B81872A2B3C8284292A3D82611A1D3F81761F2340827B252641828B2B2C4381832729
44818126284682C244414782A0363549819F34334A81B63E3C4B828325284D828E2C2D4F829331305081CE4C475181B13F3C5382D6524B5482DA564E
5582D3564D5782E0554E5982B946405A81B3403D5B82B94C445D82BD45415E82C84B465F81E1554E6182F060566282E96C5B6482DE584F6582FF7464
6681D367566881DB68576A82DE6B596A81E6725E6C82DB6C596E82D8735D6F82DB765F7182DF735D7281F992727382CF735B7582FF95767682FFAF86
7881FFA6817982FA98757A82F78E6F7C82E26B5A7D81C95C4E7F82D56A578182FA71618282D0594E8382EB65588482F3685B8681F891718781DD8164
8881E37B628A82FF8F728C82F384698D82EA86698E81D0785E9082DA6E5A9181D76E5A9381FD826A9482D867569582C461509782D75B509881B95C4C
9A82C054499B82FF73639C81EF78639E82CE6B579F81BE5B4CA182EC7460A282E9705EA382F07963A581D37D61A782D4725CA881DA755EAA82DB7A60
AB81C86D57AD81C8765CAD82D77E62AF82F37C65B182DF6E5BB281D06E59B482CA6D57B581D56F5AB682E57962B782EB8368B982A95F4BBB82D9775F
BC81CA745BBD82CF8062BE81CE8866C081B57357C281B77458C382A36B50C582C67D5FC6827E4839C7829B5242C982943D36CA819F3C37CC82702324
CD826E2323CF814C1417D0824C1416D1815F191CD381601B1DD481792727D6816B2222D7827A2B29D981611E1FDA81581A1BDB815E1D1EDD81973E37
DE82953C36DF82933B35E181933C35E382893731E4818E3C35E582903934E7828F3A34E9827F302CEA82752B28EB82521D1CED825F2421EE8182352F
F082622924F082622924F281612924F3815D2521F5813C1615F682351312F882451B18FA824A1D1AFB824B1D1BFC82572822FE824C201CFF823D1917
0083A54940028383312E028383312E0483DF5F530583CA4E480883DA544D0883DA544D0A83CA4F480C83C84E470D83CB524A0E83E163560F83DD6355
1183EA62571283EB60561483DC574F1583E257501783B2423D1883CB4C471A838F2E2E1B83A938371C839C33331E839231302083872C2C21839F3433
2283C045412383C3474325839D333327837E222528837C2125298392292C2B838B282B2C838E292B2E839D33332F83A1353430838C2E2E3283782124
338361191C34838A252936838C2B2C38838F2A2C3983A332343B838427293C838327293D837223243F836F1F2240837D25274283942F2F438383292A
4483872A2B4683C145414783CD49454983B13D3B4A83AE3B3A4C83CB45434D83AA3B394F83AA3B384F83AA3B385283B43E3C5283B43E3C5483CF4E48
5583E258505783E95E545883DA544D5A83D35F515B83EB6D5C5C83C8554A5E83C84D465F83C249446183D34F496283ED60566383D1574D6583E46557
6783DC715C6883BE594B6A83DE735D6B83E87A636C83E478616E83E178606F83D1775D7183C76D577283E886697483D57B607483D57B607683FFA77F
7783FC9B777983D87B617B83E98A6B7C83E57C637D83E183667F83D06A568083C2584B8183DA5F528383E15A518583CB574C8683E66E5C8783EC7862
8883E4755F8A83E8725F8C83D1705A8D83DC86678E83D57A609083C971599183D1765D9383D8755D9483DE7C629683E6725E9783E566589983A5493F
9A83933F379B83C24A449D83FF79689E83E6725E9F83F67B65A183C85B4EA383EA705EA483E06B59A583BE5F4EA783D4725BA883C06250A983CE6B57
AB83D4775EAC83CB6C57AD83E3735EB083C75F50B183C7574BB283C85A4DB383EC715FB583C96C56B683E17860B883D88365B983B06C52BB83C27359
BC83D78A68BE83B77C5CBF83E39A72C183CA8A66C283B97E5DC383BB7D5DC583AB6C52C683AC624DC783924A3DC8839F4F41CA838C3631CC836A2222
CD83852F2DCF835C1C1DD083521719D283511518D3835D191CD583611E1FD683842F2DD783812D2BD8838A3430DA836C2424DB83632120DD83712525
DE838E3833E0838E3833E183943C36E28395443AE4838E3933E58382322EE68386342FE88384322EEA83632422EB83712F29EC83672724EE83712B28
F0836B2D28F1836D312AF3835A2320F4834D1F1CF5833B1715F7833C1615F883431A18FA833B1614FB83481B19FC8352231FFD833F1816FF83471E1B
0085BA50470185953C37028486312F0485DE63550685DE59500785C24C460884BF49440A85CB50490B84C44D460D85E159500E85E26A591085DD5950
1184E05B521385FF6E621484E0574F1584BD4A431685B949421884C34A441A85A135341B849B32321C859731311E849C33331F85A3373621859B3232
2284B93F3D2485862A2B258585262827857C21252884741F222A847820232B847C23262C84731F222E849630302F849431303185BE4541328585292A
34847C21243584902B2D3684912D2E38848A272A3984B83A3B3A85B33D3B3B848E2C2D3D84902D2E3E847C25274084922B2D4184922E2F4384912E2E
44849731314684A93C394884CB4C464885BE46414A85C846434B84CE49464D85DB504B4E84E3554F5085F35F565184A237355384A738375484A63937
5584852C2B5785B43F3C5885D5594F5A85E15C525B84EF6E5D5C85E2574F5E85FF7A665F84B14D436185B551456285CA564B6485C95A4D6584EC7963
6785E3735E6884E776606984DC7B616A85F384696C84F27C656D85F681686F84E77B637084DC755E7285F096727385E7936F7585E58A6B7784FFAD84
7785FF98777985E389697B84F68D6F7C84F28D6E7D85DB735D7F84D867568084E262558184F5675A8385C949458484E25A518684E367588785C86050
8984E8745F8A85F181678C84EA86698D85E37C638F85CE6D589085F483699284E07C629284E07C629485C86B569584CC66549784D366559884E86B5B
9A84A13F399C859236329C84B6433E9E84E06858A084D75D51A184D45C50A385DF6757A384D96958A685C56653A684B85D4CA884EE8066A985D87960
AB84CB6F59AC84B95D4DAD84D46253AF84CD6654B184D0544BB385BE584BB484CC6654B584BE604EB685E57C63B885BD6D55B984DE8E6BBB84B17357
BC85C48462BD85C28362BF84D48A68C084CE8C68C285C18462C385D08C68C585B97559C6858F5441C885A8483FC985A3463DCA84B74942CC85631E1F
CD84812B2ACF85762124D08457181AD1855A181BD3854F1517D484651C1ED6847E2D2BD785822D2CD8849C3D38DA84752E2ADC846A2322DD85722525
DE85531719E084802C2BE184973C36E285893832E4847E332EE584863530E7846B2624E8845F1F1FEA84632322EB84722B28ED85672D27EE84772E2A
F0846D2D28F0846D2D28F2845E2421F484612723F5844E1D1BF784401716F8853E1716F984421917FB854D231EFC85491F1BFD84461B19FF8451231E
0086AC4B4202867D2F2C0386C053480486D15C500686E05A510786C04B440986C14B450A86CB51490B86D35A4F0D86CD534A0E86E269591086C95149
1186DF5B511385FF6E621486E359511586F96D5E1786D9544D1886BB44401A869432311B869430301D86932D2E1D86932D2E20867D272821866F2223
22869A2F302486842729258676202326868323272886651B1E2986751F222B86621A1D2C867F21252D867B21252F85B03A393186CE524A3186CE524A
34868D2A2C35869F313236869D33333886B03C3A3986AB3A393A86A637363B86A637363E86972E2F3E86972E2F4086B4383941869831314386993332
4586CE4B464686C94B454786BE44404886B6413E4A86B03D3B4C86CC4A464D86E6544F4F86E95E545086F45F565186DA4E4A5386AB3A385486D04845
5586B23E3B5786AF3D3A5986D9544D5A86E85C535B86D04F485D86EC67595E86F976635F86EA6F5D6086FF806A6286CF5D506485C95A4D6686F9866B
6786DA755E6886F183696986D46E5A6B86D069566C86FF8B706D86EB876A6F86FA8F707186EC8C6C7286FFA17A7386E6926F7586E781667686EE8569
7786FF95757986F6886C7B86E4745F7C86FA82697E86E8745F7E86E8745F8086BE4D458186D4554C8386B2413D8586CC584D8686D861538886D76455
8986D969578B86F082688B86F082688D86E57F658E86EF80679086DF6D5B9286F97B669386E77B639486EC7E659686EF886B9786C165529886D16856
9A86DD68589C86953E379C86953E379E86D65A4F9F86E66155A186D45B50A286CF5C4FA486E46E5CA586E2705CA786B35D4CA886C66D57AA86CE6B57
AB86BC5C4CAC86AE4C42AE86CF574DAF86DB5B51B186DC5F53B286BA5749B386A54F42B586C0574AB686C86A55B886BC7057B986B06F54BB86BE8260
BC86A36F52BD86B77C5CBF86AB7054C086C28161C286CA8A66C386CC8865C586D48766C686C97B5FC786A75646C986A0423ACA86AC433DCC86862A2B
CD867E2A29CF86521618D0865C181BD186571719D3864E1517D486581A1BD686692222D7866D2524D986802D2BDA86722826DB86702726DC8688332F
DE86591A1BE0865F1E1EE1865E1F1FE286732A27E4868F4238E68683322EE786602120E986652522EA86722B28EB86792E2AEC8676342DEE86682624
EF86612321F1855E2421F28655201EF386622E27F5864D1C1AF786371413F886391514F9863E1816FA86461B19FC864C231EFE864E2620FF86582521
0088BE534901878B38330387C050470488CA534A0687BD4B440787C44C460988C64D460A87CF544B0C88D95C510D88EE6A5B0E88EE6E5E1088F36157
1187C14C451287C84C461487DC5B511587F36A5C1787E658511988B33D3B1987BA413E1B879B33321D878129291E8886282A1F87AB37372187922D2E
2387792024248782262825877320232687611A1D2787701E212A877E21252B88711E212C87721E222E87962C2E2F87B23B3A3087FF79673288BE4641
3487B138393587A9373736879932323787B63F3D3988E5564F3A87D94E4A3B87B5403D3E88902F2F3F88952E2F4088A234344288B33F3C4387933231
44889E36344687AE3C3A48879432314987AB3A394A889F33334C88D34E494D87D8504A4E88E558504F87EC5A535287C446425387AC3A385487B43E3C
5587D64C485787C145415988F660575A87C74E475B87E95E545C87E962565E87FF816D6088FF6C616187FC7F686287D15F516487EE7C646688DE755F
6788EE7E656887D8765E6987EF7E666B87D16D586C88F78C6E6E87EE8B6C6F87F794727088E1906D7288F191707388E98F6D7587DC7E637788D36655
7788D366557988DC6E5B7B87F273617C88EC7B647D87E876617E87C563518087D166558287E167588387E46C5B8487F877648688D85D518887E36959
8987CD5D508A88EC7B638C87D46C588D87E279618F87CA62529087C75C4E9288C454499387F77A659488F674629687FA8D6F9788E5725E9987D26B57
9988C05F4F9B87DD65569D87B947419E88C154499F88BE5449A187D76053A288CC6453A487C96050A588C86352A787CC735BA887CF7B5FAA87C05C4D
AB88B44F45AC88B74640AE87BF4943AF88B1423DB187AE473FB387BE5449B487BE5247B588E0705CB687C66854B788DF8366B987BD805FBB87E19972
BC87BB7F5EBD87C88865BF87A46A50C087E69671C287E39771C387CF8363C487C37259C687C06B55C887AF473FC988AC413CCA879C4039CC87681F20
CD88692021CE8755181AD0874E1417D287541619D3885C191CD487722324D688712324D7876F2424D887732827DA887E2D2BDB87702625DD87812F2C
DE87672222E088692222E1875F1F1FE287672322E4878F3933E6876A2423E787722927E9887E342EEA8782352FEB88782D2AEC887B302CEE87612221
EF88622321F187632522F387663029F48751201DF587481B19F787451A18F888461B19F9873E1716FB88441B19FC874E251FFD874E211DFF884E211D
0089AD4C43028882322E0389DE5B510489CC534B0689B347410788BE4A430989C84E470A89E664570B89EB6A5B0D89F76F5F0E89DF5D521089CF5149
1188EF5D551289DF574F1489E45B521589DD564E1789D6514B1889D6514B1A88B33F3C1B88A337361C88A333341E8886282A1F898027282088A23233
22898A262A2388711E22258973202327897521242888751F2229888122262B897C21242C896B1C1F2E897E25272F899C35343188D65E513289D34D48
33899F37353588BB3F3E3689BF43403889F0685B3989DE59503B89FF6E623C89E95E543D88B33E3C3F89832C2B40899C35344188C543414389C54542
4489B53F3C46898228294789912E2E49898428294A889F33334C89F65C554D89DE544D4F89C8564B4F89C8564B5189DE554E5288C449445489BB413E
5688C545425789CB4D475889F361575A89C54C455B89D5574D5C89E05F535E89E459515F89F663596089FF7A696289E477606489F78A6D6589E98468
6788EE7E656889D6725C6A89DF81656B89D67B606C89F899756E89F89D776F89E28E6C7089FF97757289F991717389E78E6D7589E080657789D9725C
7889E778617989D6725C7A89DA745D7C89D768577D89FF866D7F89DA745D8189D46F5A8289E16D5B8389E4755F8589ED695A8688D85D518788D56354
8988E06F5C8A89F37D668C89F7866B8D89F176628E89E366579089E25E539189CD4F489388DA62549488F674629688FC74629789F776639989DF715D
9A88C6574B9C89C44A449D89E55E539E89CB5A4E9F89B75447A189BF6451A289C66E57A489C86C56A588C86352A789C86854A889DD6C5AAA89CD5D50
AB89B54A42AC89AC413CAE89AE413CAF89B74B43B189C6564BB289CB6C57B489C46954B589C86A55B789CF765CB889DA8968B989BE7F5FBA89CB8564
BC89E99E75BE89D38C69BF89C68462C088D0785EC289955E47C389B36C53C588D6795FC689B45A4AC789BC5448C98987332FCA88AC413CCB89792928
CD89712424CF895A1A1BD088511518D2884D1417D389641E1FD589591A1BD68956191BD789742425D9897D2B2ADA897B2A29DC89651F20DC89651F20
DE886A2423DF89772727E188722726E2895D1F1EE48985302DE5897B2E2BE7896D2826E9896A2725E9887E342EEB896B2524EC896B2524EE89602221
F0896C2A26F189692A26F3896A2C27F48959211FF588531F1DF68951201DF889411816FA89441A18FA89441A18FC894F241FFD8851211DFF894D201C
008AB44F45028A8E3532038AC65048048ACD544B068AB14740078AA7403B098ACC4F480A8AE65F540C8AD95D520D8BDE5B510F8AD3554C108AD4534B
118BDC564E138AF16157148AE35D53158AE1564F178AD8534C188BD04D481A8AC043401B8AAB3B391C8B892C2C1E8A9530301F8A942F2F208A952D2F
228A7A2124248A932A2D258A711F22268A802628288B8B2429298A6D1D202B8A721E212C8B8324272D8A8726292F8AAE3A39308AFF6C60328AE2554E
348BC44241358AD24B47368BE1534E388AF66C5E398ACE564C3B8AFF72643C8AFF695D3E8AE1544E3F8AD84E49408AB53F3D428AC84643438AB63E3C
448BA53736468BA63636478B8B2D2D498A7923254A8A8227284C8AF25A544D8AD04D484E8BFF6C5F508BE85F54518ACD4E48538AB8413E548AC04742
558BF47864578AD1584E588ADF5C515A8AF76A5C5B8BE35D535C8AC852495E8AC74B455F8ACC4A46618AFF7A67628BEF8B6C648ADC7E63668AF58B6D
668AF58B6D688BFD8F716A8AFD99766A8AFD99766C8AE5886A6D8AF49B766F8AFD9976708AD1795E728AEA9671748ADA8164748BFF9C78778AD5745C
788AE87D64798AD76F5A7A8AD9735D7C8AE678617E8AE87A637F8AE87661808AD96957828AD06152838AD86B58848AD26253868AF87160878AE76759
898AC15F4F8A8AD7735D8C8BDF77608D8AF0715F8E8AC15B4D8F8AC34944918ABD4741938A9F3C37948B832B2B968AC44944978AC85149988AEE675A
9A8AC753499C8A9335329D8AD7584E9E8AAC4E43A08AE0765FA18AD5755DA38AE68668A48ACB6B56A58AC76D57A78ABB594BA88AC86050A98AB25245
AB8AA6413BAD8ABC4943AE8ABB4A43AF8ACA574CB18ADD6A58B28BBB5649B48BBE5E4EB58ADA745DB78BE38B6BB88AE99B74B98ACF8665BA8ACA8262
BC8AFFA37BBD8AE4926FBF8AC38060C08AC17D5EC18AB97C5CC48AB06A52C48AB06A52C68AB8614EC78AC85C4EC98AA13A37CA8A8E3431CB8A722424
CD8A822A2ACE8B611D1ED08A551619D18A541619D38A692122D48A6D2323D68A631D1FD78A722424D98B772827DA8A792928DC8A632020DD8A6F2524
DF8A6C2423DF8A6C2423E18B6C2423E38A652221E48A6A2323E68A531B1BE78A652221E88A652422E98A652322EB8A622020EC8A612020EE8A672523
EF8A7B332DF18A652B26F28A6C2C28F48B551F1DF58A4F1D1BF78A411816F78A411816F98B3F1716FB8A4C231EFC8A50211EFE8A4D211DFF8A55231F
008BA2463E028B8D3532038C9C3E38058BDE5D53068BB74A42088BC74F47088CBD4A440A8BCF594E0B8BEA695A0D8BDE5B510E8BDF6255108CE55F54
118CDF5850128BE05750148BF25D55168BF45E56178BEE5B54188CBD45411A8C9F32331B8BB13D3B1D8C9831311E8C9632311F8C9B3433218B822528
228C852729248C782024258C852327268B8E282B288C7F2125298B761F232B8C731E222C8C8A25292E8B8B292B2F8BA93938308CC74B45318CE66256
338CE95B52358BCC4B46368BE1534E388BF6705F398CD85E523A8BD5594F3C8CEF63583D8BEF63583F8BEF5953408CE45650418CC44441438BB73F3D
458B932F2F468CA53535478C932F2F498CB83F3D4A8C8827294C8BF059534D8CE7544F4E8CFF7D6F508CF9655A518CE6554F538BC44843548CF66F5F
568CC96754578CC45A4C588CD2594E5A8BE85F555B8CE863575C8CD8524C5E8CE0544E5F8CEC6759618CFF9374628CFFA17B648BEC8569658CF08A6C
668CE48165688CF98D6F6A8CFA96746B8CF196736C8BEF9B756E8BEA926F6F8BFFA67D708CFFB284728CE69972738CF99875758CEC9270768CE98C6C
788CDE7E63798BDD7C627A8CD3705A7C8CE277607D8CE3735E7F8BD96B59808CE4735E828CD46756838CBE5A4B848CC35248868CD1594E888CE3735E
898BDF78608A8CE67E648C8CDD69588D8CEE67598F8CD24D48908BC54C46918CAC3F3B928C8E3130948CA13635968C9E3634978C9E3534988CD9504B
9A8CD95C519B8CC850489D8BE265579E8CD06152A08BEA7D64A18BEA8066A38CE06E5BA48CCF6051A58BCF6D58A78CD36152A88CD1574DAA8CC04943
AB8BBC4A43AC8BC74D47AE8CAA3C39B08BC04843B18CCA544AB28CD36454B48CC86854B58CCC745BB78BE38B6BB78BE38B6BB98CD98F6BBB8CD38163
BC8CDC8E6BBD8BD28B68BF8BD7926CC18CC48462C28BB17758C38CBF775BC58BBD6853C68CBD5E4DC78BC2564AC98B9B3533CA8B892D2DCC8C692222
CD8C6F2323CF8B5E1B1DD08C722324D18C631E1FD38C5B1C1DD48B712424D68C691F20D78C722223D88B7F2B2ADA8B6A2222DB8C6A2021DC8C5A1C1C
DE8B6A2323DF8B5F201FE18B6C2423E38B60201FE48C6E2725E58B702725E68B5F201FE88C682423EA8C5B1E1EEB8C571B1CED8B672423EE8C5C201F
EF8B642422F18C682724F28B561F1DF48C551D1CF58C521D1BF68B531F1DF88B3F1615F98C4E211DFA8C4E221EFC8C51231EFE8B4A1F1BFF8C4D201D
008D98423A018D8E3A35038D9A3C37048DAF463F068DD3564D078DB74A43098DBD4C450A8DD95D510C8DD85C510D8DE25D530E8DDD6154108DDD6054
118DE15951138DEE5B54148DDB534C158DE0564F178DD9534C188DC148431A8D8D2B2C1B8DA335351C8D9E35341E8DA83B381F8DAE3C3A208D973332
228D8E2A2C238D852428258D731F22268D842327288D731E22298D8322272B8D6D1D202C8D6F1D212D8D8925292F8D9F3434308DE85851328DFF7565
338DEE6056358DCA4D47368DDE6355378DED725F398DFF74633A8DE76B5B3C8DD1574D3D8DF36E5E3F8DEC695A408DE86357418DD44F49438D973030
458D983030468DAB3737478D902B2D498D9E32334A8D8C2A2B4B8D982E2F4D8DDB4F4A4F8DFB5E57508DF25953518DD34B47538DE66A5A548DFF7564
558DFF8F74578DC45C4D598DDE5F535A8DF264595B8DE3564F5C8DB13E3B5E8DED685A5F8DF17863618DFF9C79628DFF9E79638DF89874658DF49472
668DD5795F688DE887696A8DFFA47D6A8DFFA47D6D8DF09A746E8DFCA87E6F8DF7A87D708DFAAA7E728DD68B69738DFEA67D758DE48C6B768DE68D6C
788DDD745E798DD36F5A7A8DD46C587C8DE1725D7D8DE1735E7F8DF87E67808DEA735F828DEC8368838DC16150848DB85447868DC95249878DEB6357
898DF075618A8DF278638C8DDF6A598D8DD55A4F8F8D9D3634908DC54642918DB9413E938D993332948D9F3534968DD3534B978DBD4742988DCE4D47
9A8DB746409B8D812E2C9D8DC0574A9E8DDB69589F8DD16655A18D8F4339A38DC4574BA48DC35B4DA58DBD594BA78DB54F45A88DB84C43AA8DAE443E
AB8DB1423DAD8DB4433EAE8D9E3735AF8DA83E3AB08DBD4A43B28DDC745EB38DCF6D58B58DC16C55B68DC27359B88DB47759B98DD28766BB8DB36A52
BC8DDC8E6BBD8DEA9E76BF8DD28F6AC08DDA956EC28DCE8B68C38DA3604BC48DDF8668C68D9C4B3FC78DA14C40C98D822F2CCA8D812A2ACC8D692122
CD8D601E1ECF8D5B1C1DD08D671E20D18D6F2223D38D611E1FD48D641E1FD68D621B1DD78D6B1E20D98D662020DA8D672021DC8D722525DD8D662121
DE8D602020DF8D672422E18D8B3A33E28D8B3E35E48D84312EE68D752A28E78D81302CE88D762928E98D742827EB8D4A1617ED8D551B1BEE8D642221
F08D622422F18D5C211FF38D4B1818F38D4B1818F58D441616F78D300F10F88D331111F98D4E201CFB8D4F231EFC8D451E1AFE8D572521FF8D542520
008E943F38018E893933038F8D3431048EA6423C058ED4574E078EDC5950098FD95C510A8FD75D510B8EDA5F530D8ED1594E0E8ED6584F108EE36557
118ED2534B138ED5534B148FBB4943158EC34A44178FD15A4E188EDE554E1A8E902B2D1B8FAA38371D8FB63F3D1E8FB6403D1F8E9C3534218E87282A
228E90292C238F6F1E21258E91262B268F671B1E288E761F23298F711E212B8F8222262C8F992E302E8E902C2D2F8EA23635308FA83837328EFD675C
338ECB584C358FFF7B68368EE06657388ED8574E398FFC685C3A8EF571603C8EE766583E8FE36E5C3F8FEC6E5D408EFF7363418FE05D52438EAE3738
458E963030458FA43435478F952C2E498F90292C4A8E8727294C8EA236354D8FB03A394E8FE6544F4F8EF75C55518EFF5E58538FFF675D548EF4705F
558EFFA887578EC86452588EC05D4D5A8FB6433F5B8ECF49465D8FD667565E8FE3755F5F8EFC856B618FF89F78628EE6916E648EF38D6E658EFA9573
668FFDAB7F688FE99973698FFFB4856B8EFFB4866D8FFFAF826E8FF5A77C6F8EFFB486708EFFB687728EF6A078748EFFC291758EFF9F7A778FFF836C
788EEE7B64798EED7F667A8FE879627C8FDF6D5A7D8FDB63557F8EE86D5C808EE67660828EFD876D838FD76C58858ECB5249858FB6443F888FE95C53
898FF75F578A8EE865588C8ED661538D8EC64B458E8EA43836908FA93B39918EA93A38938FD45B50948EC14943968ED7544C978EF36157988FBF4642
9A8ED0534B9C8FAB3E3A9D8FA93C399E8ED56454A08FE06958A18FCE5F51A38EBF594BA48ED16252A58EC36150A78EC35449A88FD3524BAA8EB44740
AB8E923030AC8EA73A38AE8EB6423EAF8FC15047B18EBF584BB28EDD6A59B38FD37C60B58FC07258B68EC47259B88FD38F6AB98EBE805FBB8FA16E52
BC8FAB7556BD8FBA7D5DBF8FC98865C08FD6916CC18EAD7657C38EAB6A51C58FDD8265C68FC06451C78EB25849C98FBE4943CA8E722525CC8E6A2222
CE8E792626CF8F712323D08E6B2021D18E6F2323D38E762827D48F661F20D68E5C191CD78E651C1ED88E5B1A1CDA8E5C1B1DDB8E641E1FDC8E632020
DE8F752726E08E7C2B2AE18F752927E28F742827E48E682423E58E7C2C2AE68F622020E88E692423EA8F4D1517EB8E4A1416ED8E4B1617EE8E571D1D
EF8E551C1CF18E581D1DF28F4A1818F38F421515F58E431616F78E331111F88E3E1715F98E50221EFB8F582C24FC8E52241FFE8E52221EFF8F542822
00909B423B01909B413A0290893632048FA5413B0590DA5C510790D7584F0990D25C500A90D15F510B90D45E510D90E66B5A0F8FD9574F0F90D1544C
1190DC5D52138FD2524B1490D85A501590E05D521790CD564C1890CD50491A90B03B3A1B8FAA38371C90A939381E90BD47422090C043402190872A2B
22907721242490731F2225908224272790741F22289078202329907920242B908724282C908F2B2C2E8F88282A2F908B2C2C3090D749473290DF5950
3390FF7A6A3490FF7E693690FF826D3890CE4E483990E261553A90EB63573C90FF73633D90CD574D3F90EA685A4090D962544290FB675C4390D74E49
44908A2A2B4690902A2C479071202249907723254A90A433344C90A034344D909831314E90B23D3B5090D74B485290E1544E5290E1544E5490FF685D
5590FF75665790FF977E5890FF7B695A90E676605B90DE6E5B5D90E475605E90C268535F90F08B6D6190FFB7896290FFB2866390FFAB806590FBA97E
6690FFB4866890EDA2786990FEAA7F6B90FFA47C6C90FFA97F6D90FFBE8D6F90FFAD817090FFB98D7290FFA77E7390F099747590FF97767690F68269
7890FF886F7990FF846D7A90FF79667C90EE6C5C7D90D567567F90EF715F8090ED73608190F275618390DD68588490D0514A8690B4413E8790D7504A
8990C449448A90D24F498C90B63E3C8D90A436358E909632319090B13F3C9190A53B389290B3453F948FA8463E9690AC433D9790D14F499990C34843
9990C348439B90B1403C9D90A73C399E90AC3E3BA090C94945A190A93F3BA390BF4E46A48FE06355A690D1564DA790E36356A890B04C42AA90BA4B43
AB90C84B45AC90BF4641AD90A9433CAF90B04740B090CC6151B290DA7A61B490CD775DB58FC07258B690DB8968B790D08363B990E29A72BB8FA16E52
BC90BF8361BD90B87D5DBF90C18462C090C78664C290B17859C38FA86950C590EB8167C690B65E4DC790C56050C990A6403ACB909B3533CC90702524
CD907D2828CE907F2929D090691F20D190792526D3907F2A2AD4905A191BD6904B1416D790661D1FD9905F1D1EDA9053181ADC90621E1FDD8F6E2423
DE90611F1FE090772827E1907C2B2AE2907D2C2AE490712625E590652221E78F6F2524E890501819EA90451315EB90411214ED904B1517EE90421415
EF90541C1BF1904E1A1AF2903C1313F38F421515F590461717F7903F1615F8904A1D1AF990512520FB904C231EFC904E231EFE90542520FF90582822
0091943E3802918C393403918E37330492BE50470591D65F520791EC62570991DE66570A92E96A5A0C92F06E5E0D92E366580E91E464571092E36557
1192E361551391C74F471491DC60531592DD6D5A1791C75E4F1891B94A431991CB4C461B92B7423E1D91AC3C3A1E91D6504A1F91D4504A2192852B2B
2391792024249287262925918A262926918C272A28926D1D202991751F222B918423272C918A2A2B2E92AE39392F917D27283092651F203291D1534B
3391E55A523592FF866E3691DB65563892E9544F3991DB534D3B91CD62523C91DE62553D92D25B4F3F91DE67574091D064544191CA5D4F4392D6504A
449184292A469187292A4791982E30499185292A4A91A737364B91BA3F3D4D92922D2E4E91AE39385091BF42405191E2524D5292F55C555491D6514B
5692C448435791FF766A5992FF88725A91FF8F755B92FF7E6B5D91F8856B5E91FFA9855F91FFA7816192FFA8836391FFC6946491FFB5866591FFC090
6791FFB7886891F19B756991FFA87F6B92F697746C92FFA47D6E91E5936F6F91F093717192CF7F617291FFB5887392CF6F597591FA81697692EF6D5D
7892F76F5F7991FF75647A91FF77657C91DA6A587E91C760507F91C9594D8092EB705E8191FA7F688391D561528591A93C398691BA423F8791A83938
8991AC3B398A91C348438B91BB403E8D92B33E3C8F919D36349091B5403D9191D2584D9391CF584D9491C154499691A8443D9792D04E489992B13E3B
9A92D14F499B91BD48429D91BA45409E92CF4C479F91BF4742A191BC4540A291B1463FA492A43E39A591DB544DA691D3504AA891C0594CA991BA5146
AB91B5443FAC91C8534AAD91A2413AB092B36B53B192CC7A5EB291B56650B392AF6850B591DA7B61B692DA8667B891F1A178B991E19972BB91B97E5E
BC91BC815FBD92D4916BBF91CB8B67C091AD7657C291C98965C491B26550C491B26550C692B05949C791A44D41C891D55A4FCA91973332CC918D312F
CE92692121CF91762425D092641C1FD1916A1E20D392681F21D492541619D691501518D7915A1A1CD9915F1C1EDA91501718DB9256191ADD915F1E1E
DE91621F1FE0926B2122E192732726E291842F2DE491722726E5915C1E1EE7925F1E1FE89253181AEA91431214EB923E1113EC91431314EE92481617
F092521B1BF1914A1918F291471717F391471717F5913D1414F7914D1F1CF8914A211CF991512720FA92542922FC91522520FD914F1E1CFF92572520
009397413A019397423A03939238340493B749430693DE65570793C5594C0993E36B5A0A92E96A5A0C93E66E5C0C92F06E5E0E93E76A5B1093F46F5F
1193EB66591393C1574A1493E76A5A1693F075611793F278631892D15D501A93DB534C1B92B7423E1C93B33D3B1D93AB37371F93E756502192852B2B
229370222324937D222525939C303126938E2C2D2893711E212993761F232B928323272C92AA35362E93A337362F93CE484530937E2A293293CB4845
3393EE5A533492FF7A683693FF7F6B3893D14D483992F25F563A93FF91763C93FD73623E92FF74643F93F56E5E4092E66C5B4193FF7F6A4392D6504A
4593A338364593A338364793B03A394892A535354A92A136354B939830304D93B53E3C4E93C145414F93B03E3B5193D54D495393DA504B5493E6544F
5592DA504B5793C84C465992FF88725993FF74645B93F76F5F5D93F57B655E93FF816C5F93FF9B7D6193FFB18B6293FFB4896492FFD19C6593FFAE86
6793FFA77F6893FF9E7A6A92F89E776B92F697746C93FB8E706D93F68F706F93EE886B7192CF7F617293F38A6D7493ED76617492DB69587693D76A58
7793D066547993F3655A7A93FE635A7C93FF77667D93FF826B7F93EF74608093FF79668293BF52478393B03E3B8492D24F4986929430308792B33E3C
8992B13F3C8A93B83F3D8C93BE423F8D93AA3B398F93B33E3C9093AC3D3A9293B6423E9292D95F529492EE685A96939C3A369792D04E489893B7423F
9A93C045419B93C145419D93C348439E93C94D46A093CD4C47A193CD4C47A3938A2F2EA3938A2F2EA593812B2AA793BD4842A893C94D47AA93D56253
AB93D16252AC92D76555AE93BD5B4CAF93D2785EB193C47D5FB292A6664EB493B16D54B593D47F62B693BA7056B893E99E75B993F6A77CBA93EEA379
BC93D5916CBE93E49C73BF93C18462C093B87D5DC293B6775AC393C3795CC493A95B49C692B05949C793B65146C992AF413CCA93953432CC9390302F
CD927A2928CF93651D1FD0936E2022D293782526D39359181AD4935D191CD59358171AD7936E2022D893792727DA935A1B1CDC93601C1EDD93601E1E
DE93641E1FE093611E1FE193702524E2936C2524E493742726E693662121E793531B1BE8934D1818E993441315EB93461415EC93431314EE934E1819
F092521B1BF0934D1A1AF2934A1818F4934B1717F593511B1BF6925F2421F793633229F993552B23FB9252221EFC93481D1AFD93441A18FF9355231F
00959840390294984039029498403904948D36320694D85C510795EE6B5C0994CF61520A95D55C500B94EF6E5E0D94E06E5B0E94D365550F94C8544A
1194E063561294DD61541494DC6B591594F274611794E476601994E56A5A1A94DA554D1B94EF5B541C94B73F3D1E94A837361F959632312194E0554E
2294CE494624948427292594A433342695A0343428947A21242A94771F232B94761F232C94A22E312D94BB3D3D2F94C143413094CA47443294AB3A39
3395DC524C3594FF8D763695F478643894ED57513994FF665D3A94EA695A3C94EF79633D94F173603F95DB5F524094F26F5E4195C85F504394C15449
4494B34D434694852A2A4794CD46444994A938374A95B53D3B4B949930314D94BC403E4F94CF4A465094C547435194D14C485294E1534E5494BC4540
5594DA534C5794EB5A525894FE6C5E5A95EB725F5B94FF75645D94FF826B5E94FF7F696094DD78606194FD8C6F6394FF95776494FFA9846594FFA07C
6794FFA27E6894FF8F726994FF92736B94FFA7826C94FFAD866D94FFA07C6F94FF97777194F4876B7294E97B637394EA7E657594F97C667794F06E5D
7894DD5D527994D3584E7A94DE5C517C95EB61567E94FD75637E94FD75638094E45B528194E95E548394A738378494B73E3C8694912F2F8894CF4A46
8994A735358A94A737368B94B03C3A8D94B53E3C8F949C34339094B23B3A9194B03C3A9394B73F3D9494AA3B399695BF46429794E65F549995B23E3B
9A94C445429C94E1554E9D94D8544C9F94AA3D3A9F94AA3D3AA194B13E3BA294B03B3AA4948F312FA5948C302FA794A63B38A8949F3936A994DB584F
AB94D1514AAC94EA6256AE94CE745CAF94BE6E56B094CD7D60B294D18364B394D97E62B594BD6E56B695EB8E6DB795D68E6AB994C38462BA94DF9871
BC94C68764BE95E09971BF94DC966FC094CD8C68C194BD8160C394A4644DC594CB6553C694DE6858C895C1554AC9949B3B36CA94852D2CCC947D2828
CD94842C2BCF946B2021D0946C2122D194772727D394551719D595671E20D694621C1ED794742626D894742626DA94642020DB94702424DD946E2423
DE94601C1EDF94611D1EE194652020E2957B2928E4948D302FE694602020E794682222E8945D1F1EEA94471416EB94481516ED94481516EE954F1819
EF955B1D1DF1945C201FF294511B1BF494421515F594441717F79467362CF894572A23F994562B23FA944E201DFC953C1615FD944D1F1CFF944D1F1C
0096883C350195953F380396B64C44049586322F0695D65D510795EE6B5C0896F175620A95D55C500B96E464570D96D869580E96E267581096D75E52
1196DD62551395E96F5D1496DF6C5A1596EE715F1795F47E671996E86C5C1A95E05E531B96DE60541D95A036351E9598303120969E35342196953432
2296C147422396D9524C25969F34332695A0343428968A282A29968E272A2A968D2A2C2C968E262A2E95A736362F95AD3B393095B8423E3195B13D3B
3395DC524C3596C84D463695F478643795C2564A3995D74F4A3B96FF70623C95FE76643D96F7685C3F96E566584096CD64534296EE75614395DC6C59
4495F870604696C147434795BA413F4995AB3C394A969F35344C96C747444C958B2B2C4E96BA45405095D14C475195C549445396D14D485495F05B54
5696F76A5C5795DD5E525896F86D5E5996FF76665B96F56D5E5D95E8705D5E96F07C656096EC705E6196E76B5B6296F878646396FF8B726595FF9A7A
6696F37A646895FE80696A96ED74606B95F77F686C96F976636E96FF866D6F95FD866C7095F7876B7296D06B577396CF65547596E56B5A7695E86C5B
7796F27A647996DF5D527B96CD4D477C95EB61567E96AB39387F96932E2F81969F33338195C241408396A1343484959530308695922F2F8795AB3737
8895A835368A969D31328C969F32338D96B53E3C8F9597303090959C30319296C546429295B03C3A94959F37359595B8423F97968D312F9995B23E3B
9A96882B2B9B96912D2E9D95D84D499E96CE4B46A096A13836A1969A3433A296923130A495923230A5957C2A29A7968C2F2EA8959E3634A996C84B45
AB95CD554BAD96EA8568AD95E07760AF96C8745BB095D18163B295D07D60B495C97259B495C97259B695EB8E6DB896D6926CB995ECA177BB96C18361
BC95DF9871BD96CC8B67BE95E09971C196E29972C295D68967C396C9795EC4969E5644C696C66050C795CE6152C996AE413CCA95892E2DCC957F2829
CD957E2828CF966C2021D096722424D1966B2021D39560191CD4954E1417D696832B2BD795782928D995692322DA96752727DC96612020DD965F1E1E
DE9557191BE096601E1FE195672021E3957E2D2BE496953834E595772928E695682322E9955A1D1DE9965B1D1DEB95491516ED964E1618EE964D1718
EF964F1919F196531C1BF295481717F495411414F5966D2F29F6956D362CF896583026F9965B2923FB954F211DFC96481C1AFE954B1F1CFF964C201C
009796403902979E433C03979D403A04979238340597AA433D0797D75C510997EB75610A97D65E520B97ED62570C97F874620E97E76A5A1097DC6456
1197DD69581297E560551497E6735F1597E66F5D1797FF78651897EB695A1A97E1705C1B97EA6B5B1D97CD4D471E97932F2F1F97A434342197C14341
2297C447432497B13F3C2597B83F3D279799313128978425282997741F232B977F24272C978726292E97B138392F97AA36373097A938373297AC3B39
339793302F3597E4554F3697FF806E3897EE705E3997CB4A463A97C04B443C97FF816E3D97E660553F97FF78684097F372604197F577634397FE7B66
4497E5725E4697CF554B4797E0544E4997CA4A454A97A134344B97932E2F4D97DC504B4E97DE524D5097C047425197C246425297BF46415497E25B52
5597E962565797FC6F605897EE63585A97FC71615B97FF6E615C97FD71615E97ED7C646097EA6C5C6197EA735F6397FF7D686497FF7C676597FF9378
6797F575626897FD71616997FF85716B97FF70616C97F96E5F6D97FF7A686F97FD7C677097FF7D697297F378637397E96B5B7597EB75607697E9705D
7797C85C4E7997CC4E477A97C64B457C97CA4A467E97B13F3C7F97D94E4A8097BF403F8197C1414083979C3332849796313186976C1F218797962D2F
8997932F2F8B97B3413D8C97CA4A458D97E6524E8F97C748449097BE42409197D24D489397DD514C9497DD534D9697D94D4997979431309897AC3938
9A976A20219B978228299D97C344419E97C34541A097BC413FA197A13836A3979A3433A497B63F3DA597983432A797A53B38A897983633A997953432
AB97C8544AAC97FE7F68AE97ED8A6BAF97E18768B197E08668B297CA765CB397E78267B597E68869B697EC8F6EB897FFAF82BA97D7926DBB97C58764
BC97C08361BD97CC8B67BF97BE8260C197CB8564C197CB8564C497C36954C597C26451C697B25447C797CD6252C997A23D39CB97872E2DCC97792727
CD97792626CE977D2828D0976F2223D197641B1ED3975B1A1CD4975B1B1CD597671F20D797702424D9977E2C2ADA976A2323DC97772827DD97692222
DE975E1F1FE097772727E1976A2222E29784302DE49787312EE6976D2524E797702525E8976A2323EA975D1E1EEB97571C1CEC97441415EE97481516
EF975C1D1DF197571D1CF297491717F3973D1313F5977C3830F69769352BF8974E2A22F997461D1AFB9750211DFC97401817FE9751241FFF9751231F
009994413902999340390398AD484104989B3D380598A73F3B0798DF5E530898EF705F0A98DB62540C98E85E540D99F261570F99ED61561098FA6D5F
1199FF6F611399EB64581499E46E5C1698F380671799F271601898D562531A99FB76641B99F0705F1C98D6554D1E99E0574F1F99C94B462099BA3E3D
2298DE4F4B2498E3554F2598B33C3B2699CC48452799A8383729988224272B988C282B2C988727292E98B53A3A2F999F32323099AF39383198A23635
33989F36353498C048433698F4665A3898D367563998DA524C3A99C34F473C99FF7F6B3E98ED5F553F98FF6F624098F46E5E4299F2715F4398CB574C
4499F0725F4699FF73644899FB5F574899FB5F574A98B6403D4B98A537364D99CF4C474F99CD47444F99CD47445298C24B445398E35F545498DD5C51
5698E868595799D95E525899DC63555A98D55F525B98DD6B595C98DD705C5E98E777616099E3755F6198F075616298D365556498F971606599F87060
6699F564596899EB58516998FF6E636B98FF79676C99FA695C6E98F373606F98FE6F607098FF826F7299FF79697498E5725E7598ED77627699E97560
7898CD524A7999E462557A98FC635A7C99DB534C7D98FD60587F99DF524C8099D64E498198FF675F8398C449448599C74341869898313187987B2527
8998AB3A388A99E068588C99BF48428D98D74E498E99DF514C9099D7504A9199AE3A39929896313194999A30319598B63E3C9799A434349898B13A3A
9A98902F2F9C99A135349D99B83F3D9F98AB3C39A098A73B38A199903130A398AF3E3BA498AD3B39A59984292AA698993232A8989C3433A998AF403C
AB98BC4D45AD98F58068AE99CD7059AF98FC9373B199BE6E56B299C07258B399EC8F6EB598BB7157B798D38062B899F09873B999FFAF82BB98BC805F
BC99CC8B67BE99DB966FBF99C28462C099CD8162C298C97059C398D0755CC498C46452C699B75548C799C86352C998C15349CB98983432CC987E2C2A
CD98722525CF98662020D0986E2122D1996D2022D3996B2122D499752525D599732525D799752425D899812A2ADA98712625DB99832E2CDD98742726
DE986B2323E09988312EE198802F2CE2988C3531E4988A3330E5989B3A35E798772927E998621F1FE999571C1CEB986B2323EC984A1617EE984C1718
F0985C1E1EF0985C1E1EF298411615F49973332CF599652E27F69866352BF898522A22F99847201CFB993C1615FC99451C19FD99552621FF98562520
009A97423A029A96423A039AB85046049A9B3E39069AA73F3B079AC24F47099ADF6C5A0A99E06A590B9ACF554C0D9AD9554E0E9AE96056109AD9574E
119AE05A51139AE46457149AEF76621699EF76611799F27160199AEF6D5D1A9AD85D511B9AD961531D9ADB5E521E9AE05A51209ADB514B209ADB514B
239AA13334239AA13334259AA93B38269AD74B48289AAD37372A9A8C2B2C2B998527292C999A2F302D9A85292A2F9AA03534309A922F2F319A983131
3399AF3E3B359ADB544D369ADC554E389AFF886F399AE76D5C3A9AD0584E3C9ADB67573D9AFF79673F9AF87060409AFF9075429AFF9079439AFF675C
459ABD5448469AD1544B479AED5A53499AD9504A4A9ABC423F4C9AD24C484D9A9232304E9A9D33334F9AC23F3F519AFF7065539AD25C50549AF67562
559AE6725E569AE3705D599ACE6453599ACE64535B99E87D645D9AFF896F5E9AE77962609AE36C5B619AE76A5A639AEC6F5E639AEC6F5E659ACD4F48
679AD14D48689ADF534D6A9AE158506B9AFF6F626C9AFF73646D9AFE645A6F9AED695A719AFF7566729AEF6E5D739AFF806A759AEC7460769AFA7F68
789ADB6857799AD263537A9AE76B5B7C9AA63E3A7D9AC147427E9ABD4440809AC24642829AA73937839AAF3B39849AB6403D869AE855508799AB3B39
899ADA5F528A9AD5584E8C9AB549418D9AB1443E8E9AC95149909AA53937919AA93837939AA63636949AAC3938959A983231979A922B2D999AD54A47
999AD54A479C9AC850489D99B83F3D9F9AB13A3A9F9AB13A3AA19AA03735A39A872B2BA49A952F30A59A943030A79A9F3634A89AA53A38AA9AC05348
AB9AD36253AD9AD36F5AAE99CD7059B09AC86B56B09AC86B56B29ACB775DB49AFFA37CB59AC87C5FB69ABB6C55B89AE79470BA9AF4A67BBB9ADA956E
BC99CC8B67BD99E49C74BF9ABC7F5FC09AC67A5DC19AC16F57C39AC66854C59ABE6652C69AAF5145C79AC36552C99AB14C42CB9AB1403CCC9A903130
CD9A8F302FCE9A963432D09A772626D29A6D2022D39A6D2222D59A7E2929D59A7E2929D79A712525D99A89302EDA99862E2DDB9A87312EDD9A9D3C37
DF9A953834DF9A953834E19A7D2F2CE39A953934E49A84332EE69A963834E79A752927E899622221EA995B1D1DEB9A541A1BEC994D1718EE9A4B1718
EF9A4D1919F19A541C1CF29A561D1CF49A70352DF59A67372DF79A66382DF89A4F2620F99A491F1BFB9A2D1010FC9A542721FE9A51221EFF99562621
009B924038029B97423A039BA4483F049B983D38069B923633079BBF4D45099BE267580A9BF1705F0B9BCD584D0D9BCB50490E9CD0544B109BD0524A
119CDF5D52139BF46F5F149CDB6455159CF27461179BE76D5C189BF6655A1A9CE85A521B9BEF6B5C1C9BE362551E9BEE61571F9BED6056219BB23F3C
229B8F2C2D239C872629259BA33635269BA23233289BAD3938299B922C2D2B9C9A30312C9B8A292B2D9B9E33332F9BC0413F309BB53C3B329BA43736
339C8E2E2E359BD8524B379BF16B5C379BF16B5C399BFF7E6A3A9BEA6B5B3C9CFD836B3D9BD86A583F9BEB685A409BE76759429BFF7D6C439CFF6A60
459BFF806A469BA4493F479BBA4842499BB7413E4A9BAD3D3A4B9BC044414C9BBC423F4E9C8E2A2C509CAB3E3A519CC54944539BEC6F5D549BF17662
559BE16959579CFF7F6A589CE277605A9CDD79605B9BF381685D9BF47F675E9BFF826A609BDD6958619BCA5F50629BE46658649CE76156659BE75F54
679BC6544A689BC350476A9BDA564E6B9BF65D566C9BEF5D556E9BFF79696F9BFE7362719BF2665A729BF16B5C739BFA7965759CFC7965769CFF846E
789CE96B5B799CF06A5B7A9CE662567C9BE65B527D9BCA4E477F9BDC534C809BCF4D47829CD8524B839BD8514B849BC04842869BF05E55879BFF7161
899BE06C5A8B9BBA5A4B8C9BD061528D9CE866588E9CE55951909CBE4541919BB9423E939C972F30949BA73636969B912C2D979B912B2D989BAD3737
9A9B9C32329B9BC54A449D9BC54A459E9B993332A09BAA3A38A19BA63837A29BA23534A49C8E2E2EA59C832B2BA79BAB3938A89B922F2FAA9BE35E53
AB9BD76254AD9BDC705CAE9BD56A58AF9BC76854B19BB66A53B29CC97A5EB39BC97259B59CE6896AB79BE38D6BB89BCD7B5FB99BDD926DBA9BFFAE81
BC9CE59D74BD9BCD8C68BF9BB97659C09BBC6E56C29CD1745CC39BD3705AC59BB25D4CC69BB05647C79CD06C58C99CA2413ACA9BAB423CCC9C933934
CD9C812D2BCE9B89312FD09B6D2223D29C732224D39C7F2829D59B6E2323D59B6E2323D79C943231D89B89302EDA9BB94D44DC9BC55349DD9C8E3431
DE9BA3403ADF9B9F3F39E19B883430E39C8C3531E49C923934E59B893430E79C6E2625E99B5C1F1EE99B5C1F1EEB9B511A1AEC9B5B1D1DEE9C4E1819
EF9B5B1E1EF19C521B1BF39B6C2E28F39B6C2E28F59B6C3C30F79B5A2D25F89B52241FFA9B451918FA9B451918FC9B51221EFE9C4A201CFF9C4E211D
009D9A433B019D9D443C039D99423B049D993F39069D8F3633079CC14E46099DE8695A0A9CE8685A0B9CDB66560D9CCC50490F9CDF5F530F9DE66B5B
119DEA5C53139DF26D5D149DE5715E159CF27461179DF06559189DEF5C541A9CE85A521B9DED695A1D9CEE6A5B1E9DF360571F9DD34F49219DE1534E
229DCA4A45249D93282C259D8F292C279D7A2325289D7421232A9DAC35362A9DAC35362C9DA435352D9CAB38372F9CAB3637309DA63435319DAB3536
339DB83F3D349DB13C3B369DC74944379DDD534D399DFF7E6B3B9DE35F543B9CF26A5C3D9DFF87703F9DF56D5E409DE35951419DEE6257439CFF6A60
449CED5751469DFF7869479DFD7362499D9C37354A9DC541404C9DA134344D9DA432344E9C8E2A2C4F9C8D2D2D519DE25C52539DC85E4F549CFE7362
569DFF7C6B579DFF8E75589DFF9A7A5A9DF38A6D5B9CD0735B5C9DE47F645E9DFE7B66609DE66D5C619DFF7C68629CEA6B5B649DFD7664659DE16F5C
669DFF7162689CDE66576A9DD2594E6B9DDD66566C9DDA5D526D9DE666586F9DE46959719DCA5D4F729DE76356749CFF856F759DF77361769DFC7362
789DE65D53799DFF6E627A9DCE4F487C9CFF6C607D9CDD5E527F9DD7584F819DDF5B51829DDD564E839DF05D55859DFF7664869DFF8C73879CE36E5C
899DF98A6D8A9DF181678C9DE45E548D9DE759518E9DDD544D909CBE4541929D972D2F939D9F3434949C822628969D832829979D87292A999DAA3837
9A9CA739379B9D92302F9C9DB73E3C9E9D9A32329F9D902D2EA19D87292AA39D9B3232A49DA33736A59C832B2BA79DA03936A89DB74841A99DD96556
AB9CE16D5BAC9DBE594BAD9DBB594BB09CD17E61B19DD68364B29CC97A5EB39DAF6850B59DD97B61B69DD98164B89CFE9D78B99CFCAA7FBA9CF5A77C
BC9DD5926CBD9DDE9870BF9DB26C53C09DB76450C19DD06B57C39DD27A5FC59CA75244C69DB45949C79DBD5C4DC99DAF4941CB9CB14740CC9D86302E
CD9C812D2BCF9D9A3734D09D792928D29D611D1ED39D7E2929D49D812B2AD69D8B302ED79C943231D89D903632DA9D88332FDB9CAF463FDC9D86302D
DE9D84302DE09CA53F3AE19D8D3230E39C8C3531E49D85312EE59D86322FE79D782B29E99D6C2624EA9D652322EB9C5C1E1EEC9D581C1CEE9D551C1C
F09D5F201FF19D541D1CF29D863E35F39C6B372DF59D744736F69D61352AF89D4B221DF99D3A1414FB9D49211CFD9C4B221DFE9D4F2520FF9D532721
009E97413A029E954139039E97423A049EB54D44069E9B3B37079EAE453F089EDA5A500A9EEC715F0B9FEE7A640D9EC8534A0E9FE65F55109EE75E54
119ECB534A139EE26557149FFF8A71169EE05C52179EF35F56189EDE554E199EC049441B9EF56B5D1D9EF06C5D1E9EEB63571F9EF15E55219EE95751
239EA93837239EA93837259E8A272A269EA53234289E7F27282A9EAC35362B9E9D2F312C9E952C2E2E9E9E30322F9F973030309EA63535329EB33939
339ED44746359EC44441369EC34743379ED9504B399EFF78683B9EFF695E3C9EFE71613D9EF76B5D3F9EF0685A409FDE574F429EEE5E55439EF25A54
449EFF5E58469EE15950479EFF6D61499ED64E494A9E9E34334C9E892D2D4D9E8D2C2D4F9EA93A384F9EA93A38519EF36E5E539EFF816B549EFD7362
559EC3594C579EFF816D589EFF8D745A9EFFA4815B9EFC94735D9EDB6C595E9EDB6A58609EFF7966619ED86153639EF77B65649EFF806A659FF1695B
669FEC6659689EF16B5C6A9ED960536B9EEB6D5C6C9EF56B5D6E9ED868576F9ECE6051709EF67964729EF36D5E739EE86759759EE06054779EE26356
789ED2574D799ED95B507A9EED5E557C9EE15C527D9EFF74637F9ED66655809EA74A40829EC84F47839ED8554D859FC45449869EF57763879EFF9D7F
899EF075618A9ED35B4F8B9ED3534B8D9EE65F548E9EC04742909ECB4644919EA93435929EA03233949E9F3333969E88292A979E762325999E9C3534
9A9E9D34339B9E882D2D9D9EC046429E9E942F2F9F9E88292AA19E7A2426A39E953030A49E9F3534A59ED9584FA69EEE685AA89EBA5247AA9EC65F4F
AB9ED36A57AD9EBC6B54AE9FAE6951AF9ECB7B5FB19FB06851B29ECB7B5EB49EC07259B59ECA725AB69EDD7B62B89EE68769B99EDA8A69BB9EF0A379
BC9EE69C74BE9EE28E6CBF9ECC7A5EC09EB46952C19EC46D56C39EDB7E62C59ECF735BC69EB75E4CC79EAC5948C99FC96553CB9EC7564BCC9EA8453D
CD9E7F2A29CE9E862F2DD09F822B2AD19E712324D39E792827D49E782727D69E7D2B2AD79E812E2CD89EA63F3ADA9E933532DC9E993935DD9E983935
DE9FA13D38E09E913632E19E83312DE39E6D2725E49E652422E59E7C2D2AE79E85302DE99E81302DEA9E602120EB9E581F1EED9E602020EE9E5B1E1E
F09E591C1CF09E591C1CF29E7E3F34F49E753C31F59E774838F69E69352CF89E4A201CF99F3C1715FB9E552822FC9E542621FD9E572922FF9E552922
00A0A7494101A0A3483F039FA7494004A0B24E44069F9F3E3907A0A13E39099FDC5C520AA0E464570BA0FF856D0DA0E060540EA0DF5C5210A0E36959
11A0E4625613A0ED695A14A0F77160159FED6A5B16A0F97060189FD1524B1A9FF56D5E1B9FF0685B1DA0EE695B1EA0EE60561FA0E35A5120A0E35850
229FE6575024A0EA5851259F9A2F3027A0A8333528A089272A2AA0922C2E2B9F962C2E2CA08B282B2EA0A631332FA09D3032309F993131329F983030
339FA8343535A098323137A0A93837389FCD494639A0E858513B9FFF695E3CA0EE65593DA0E468593EA0DF5F53409FDE574F42A0E75951439FCA4C46
45A0D04343469FD8534C479FFA665B49A0C044414AA09732314C9FA836364DA0DD4B494E9F9D3232509FDD554E519FEE6B5C539FE26758549FF76B5D
569FEA665957A0FA766358A0FF846C5A9FFF8C6F5BA0EC7A635D9FED7E655EA0DE755F60A0D3655561A0E8695A62A0FA746364A0E3695965A0CE594E
679FD55F5268A0FF7F6969A0F573616AA0D15E506CA0FF826D6DA0F576636FA0D75F52709FC7574C729FFF726273A0EB695A759FE2655777A0FA7B66
78A0F3766279A0C55F4F7BA0DC5F537C9FEA695A7EA0F160567F9FFF887180A0FF7363829FC55249839FC5504785A0E2645686A0FF776588A0FF846E
899FD160528A9FCD594D8BA0C24D458D9FCF4C478FA0913331909F8E2E2E919FC3444193A08B2B2C94A084282996A0892C2C979F8D2D2D98A0AF3D3A
9A9FD34D489CA08C2C2C9DA083292A9EA07C2727A0A0832A2AA19FB23B3AA29F9F3434A4A0D7514BA59FE15F53A6A0CC4E47A8A0ED725FA9A0DC705C
ABA0E08C6AACA0D48B68AEA0BC765AAFA0A7644DB1A0DC7A61B2A0DE7F64B3A0CC7F61B5A0B76B53B7A0DF7F64B8A0DF8064BA9FF29D76BB9FE49972
BC9FD8916CBD9FC57A5DBF9FBE7358C09FD08263C1A0C57158C49FB96651C59FBF6853C69FD7705BC7A0D0745CC9A0C16150CAA0BA5348CBA0C04C45
CDA06D2423CFA07C2B29D09F822B2AD2A07A2A29D29F802B2AD59F772727D69F903531D79F9B4139D8A0953633DA9F7E2E2BDCA0792828DDA0792928
DE9FA13D38DF9F82322EE1A08F3531E3A08A312FE4A07E2D2BE6A06B2725E79F933A34E89F893430EAA08C3632EB9F7B2D2AEC9F632422EEA0561D1C
F0A0471717F1A075352EF2A07E4135F4A0754435F59F704032F6A064342AF89F3E1816F9A0371513FBA0572923FC9F542721FE9F532520FFA0552822
00A1B04D4401A1B14D4402A1A84A4104A1AE4C4306A19D3D3907A19B3B3708A1CA524A0AA1EA64580BA1FE70610DA1E45A520FA1FF786810A1FF7D6B
11A1F7655A13A1E8615614A1E9665815A1EA5F5517A1FF706218A1FD695D1AA1E95F551BA1E260541DA1EC685A1EA1D7594F1FA1DB5C5121A1DC544D
22A1EE5A5324A1E7575025A1D34F4926A1D54F4A28A18D282B2AA18025272BA18C292B2CA17F24262DA16B1C202FA1B7393A30A1942D2E32A1982E2F
33A19C313235A190302F36A1C6494438A1BE3F3E39A1D34D483BA1FF645C3BA1FF645C3DA1FF76653EA1E45E5441A1CF4D4741A1CF4D4743A1F35B54
45A1A4353546A1F55A5448A1E3554F49A1A937374AA1C542414CA19630304DA17D28284EA1AE363750A1F76F5F51A1FF866F52A1F86E5F54A1C5564A
56A1FF786557A1EA746058A1FF886D59A1FF8B6F5BA1DF77605CA1EA7B635EA1FF886E5FA1D26E5961A1D15B4F62A1CF5C4F64A1DE695865A1E8705D
67A1E16E5B68A1EF74606AA1E26E5B6AA1E26E5B6CA1C961516DA1CB5C4F6FA1CF5B4F70A1C95C4E72A1FB706073A1EC715F75A1E9735F77A1F37863
78A1E76F5C79A1EF715F7AA1E260547CA1E057507DA1DA5B507FA1ED6D5D80A1FE6B5E82A1DD595083A1E75D5485A1F3615786A1FF6B6088A1FF6B60
89A1F75E578AA1FF645B8CA1D9514B8DA1BD46418FA1A3393790A17E242691A19A2C2F93A1A9333594A1A4343496A1B73D3C97A1B03A3999A1D7514B
9AA1C749449BA1892D2D9DA1A736369EA1A03634A0A19D3534A1A1C64F47A2A1D5564DA4A1C14D45A5A1D1514AA7A1D0584DA8A1EB6A5BA9A1FF8E71
ABA1E3906DACA1DB926DAEA1E5936FAFA1DB8D6AB1A1BF6551B2A1C66F58B3A1C5765BB5A1D08062B7A1BF7057B8A1DA7D62B9A1D98566BAA1D08665
BCA1CD8B67BDA1BF785BBFA1DD8B6AC1A1DC7E63C2A1C76A55C3A1EB8A6BC4A1D1705AC6A1CC6754C7A1D4735CC9A1B9594ACAA1AE4E43CCA1953332
CDA18E2F2FCEA1852D2CD0A1973733D1A18F302FD3A18F3230D4A1812D2BD6A1B34F44D7A1A4443CD8A1993A35DAA1852F2DDBA1802C2BDDA1822C2B
DEA17D2B29E0A1802D2BE1A1943834E2A17C2E2BE4A17F2E2BE5A16C2624E7A187312EE9A17D2F2CE9A17D2F2CEBA18A3530ECA1702A27EEA1662523
EFA15B201EF1A174352DF2A1743A30F4A1794A39F5A16C3D30F7A1582822F8A1451B19F9A1441A18FBA1582B24FCA15B2D25FEA15A2B24FFA1552822
00A2AD4C4301A3B04D4402A2A74A4104A2B14E4406A28F393407A395393508A2C34D460AA3E05E530BA3DC5A500DA2F360570EA3C049440FA2E15850
11A2EB605613A2E7605514A2EF655916A2FF6B6217A2ED5C5418A2F25D551AA3F4675B1BA2E960551DA3FA655A1EA2F970601FA2FF706121A2DF554E
22A2E5575024A3EA5E5425A2F05A5427A2BB434028A28B282A29A28625282BA27E24262CA38A262A2EA37D24262FA294282C30A28E2C2D32A28C2C2D
33A2A0353434A2A6393737A2B23E3B38A27D272739A39630303AA2E0524D3CA3EE59533EA3CB47443FA2E5585040A3D74F4A42A3CD4A4643A2DD524C
45A2BE434046A3BF434047A3E1554F49A3BC3F3E4AA29F33334CA2B83F3D4DA38D2A2C4EA287272950A3FF736351A2FF7A6753A2EA6C5C54A2DE6657
55A2BB514757A2FD866C58A3F783695AA3FE8A6E5BA2FC92725CA3E686695EA3E874605FA2E1745E61A3F8756362A2D45D5164A3DF755F65A2F67964
66A2F4786468A3D06B576AA3F57B656BA3FD7E686DA2E065566EA2DD64566FA3F97D6771A3BF5B4C72A2C6574B74A2F7756275A2FB756376A2ED715E
78A2FF675C79A3FF74677BA2E064567CA2F3695C7EA2FB60587FA2F75E5680A3E0544E82A3CD4C4783A3D34F4985A2E2544E86A3BE454187A3CF4D48
89A2E2544E8BA2FF655E8BA3D94D498DA3BA433F8EA2B23B3A90A277242591A3932D2E93A28B292B94A3A1333396A2912E2E97A2A4393799A3AD3637
9AA2A737369BA29430309CA38F2D2E9EA2BB3F3D9FA2F75D56A1A2CB5149A3A2C45148A4A2D05D50A5A3C95A4DA7A3D46756A8A3CF705AAAA3F1876B
ABA2D08062ACA2E18F6DAEA2E98F6EAFA2BA6D55B0A2BF6652B2A3E37B62B4A2D47D61B5A2C7795DB6A3B75D4CB8A3C06652BAA3B67458BBA3C68664
BCA2DA906CBDA2C1775BBFA2D58465C0A3B16851C1A2D97D62C3A2C46A55C5A2AF5949C6A2C66A55C7A3C96D57C9A3B25849CAA28F4137CCA2852D2C
CDA27C2828CFA3872E2DD0A3852D2CD2A2943331D3A38D312FD5A2BD4A43D6A2B54D43D7A2A3433CD9A38A3330DAA28E3431DBA2822F2CDDA284312E
DEA37C2E2BE0A286332FE1A3822F2CE3A3612020E4A3702525E5A2822F2CE7A3662121E8A36F2625EAA3612221EBA28D3631ECA3782C29EEA2762B29
EFA36B2624F1A2763A30F2A3814839F4A2784A39F5A36F4736F7A255231FF8A3391614F9A2481F1BFBA2562922FCA3562923FEA2572A23FFA2592B24
00A4AD4C4302A4B04E4403A4B4504604A4B14F4506A3963B3707A48D363209A4D0564D0AA4CD544B0CA4E85E550CA4E85E550FA4CF504A0FA4CF504A
11A4E8595213A4FA695D14A4F35F5716A4CE4E4817A4E3564F19A4F25C551AA3F4675B1BA3F065591CA4DB564E1EA4FF645B1FA4ED5B5321A3DB574F
23A4D4554D23A4D4554D25A4F4615727A4D9504B28A3B33D3B2AA4952D2E2BA48D2B2C2CA48D2B2D2DA48925292FA482282931A4B0393932A3AB3A39
33A4BD444034A4CC494536A4C7464338A49C353439A48D2D2D3BA4E7534F3CA4EE5A533DA4DC514C3FA4FF625A40A4EF5A5341A4D04E4843A4E3534E
44A3E1534D46A4F1575247A4F75D5649A4A83B384AA4982F304BA49B2F304DA487292B4EA48D2C2D50A4E35D5351A4FF706453A4E6605554A4FF7262
55A3DE655657A4C76E5858A4FD836B59A4FF9D7C5BA4FF9D785DA4FF8E715EA4DA715C5FA4E4685960A4EF756162A4FD856B64A3DF755F65A4FB7F68
66A4FE896E68A4EB7B6469A4E065566BA4DB5B516CA4F164596EA4FF76646FA4FF876F70A4FF907572A4F97D6773A3DB705C75A4DF645676A4CB574C
78A4B6464079A4AC423C7BA4B4413D7CA4B8413E7DA4B13F3C7EA4B8433F80A4BD434082A3CD4C4783A4D04B4784A4C5474386A4F35B5487A4D9524C
89A4C045418AA49C36348CA4C646438DA4AF3D3A8FA38C2C2D90A4A2323391A4A8373693A4B43A3A94A4A1333496A4C2474297A4B83E3C98A49B3232
9AA49A2F309BA49E33339CA49935339EA4C24D46A0A4F16258A1A4BB4440A2A4F46057A4A4E06556A5A4F96B5DA6A4F27562A8A4F28268AAA4D97960
ABA4EE8E6EACA4D78D6AAEA3D97A60AFA4BC6350B1A4B95E4DB2A4E77E64B4A4E17A62B5A4E07860B6A4D36D59B8A4B26650B9A4D68968BBA4D6906B
BCA3BF7E5EBEA3C47A5DBFA4C4775CC0A4D0765DC1A3B66651C3A4D06E59C5A4BE6551C6A4C16552C7A4D26F59C9A4B85A4BCAA4BA5649CCA47B2928
CDA4822C2BCFA4782827D0A4852C2BD1A39A3533D3A4A43C38D5A48C3230D6A4953332D7A4752A28D8A4963533DAA4702525DBA4621F1FDDA46D2424
DEA37C2E2BE0A4782827E1A4732726E2A4682222E4A4732626E6A3692222E6A4621F20E8A4692323EAA3612221EBA36A2624ECA47D2F2CEEA4692423
EFA46C2725F1A4864739F2A47D4838F3A4895943F5A4724435F6A4623229F8A4491E1BF9A44D2821FBA4552822FCA450251FFEA4562822FFA4552822
00A5B3504601A5B04F4403A5AA4C4204A5B14F4505A5B6514707A58F383409A5CA524A0AA5D5564E0CA5DC5C510DA6CF534B0EA5A73F3B0FA5CF524A
11A5C2494413A5E7595214A5E1575016A5DC524C17A5E2534E18A5DB534C1AA5CC4C471BA5DA514C1DA6C947441EA5D7504A1FA5E6565020A6CB4B46
22A5E45F5424A5D0504925A5EB5E5526A5ED595328A5C5484429A59A33322BA5962E2F2CA58127282EA5A733352FA5B53B3B30A5972F3032A5BD423F
33A5CD484535A5B03C3A36A5B33A3A37A5E4534E39A6902C2D3AA6E5544E3CA5FF625B3DA5A638373FA5D04D4840A6F65C5541A5E1544E43A6C14441
45A5C9474445A5C9474448A5EA565049A6D84F4A4AA587282A4CA5AC35364DA6A834354EA5A434344FA6DD514C52A5FF7B6A53A5FF7A6854A5E36758
55A5F1796357A6EE7F6658A5F3856A59A5FF89705BA5FF99775DA5ED82675EA6DB6C595FA5E36D5B61A5FF836B62A5FF876D64A6E46C5B65A5FF7B67
67A5F77D6768A6FF6F6169A5E55B526BA5D460526CA5FC78646EA6FF8E736FA6E7776170A6DB605372A5FF786574A6F2675A75A6FA716177A6C34C45
78A5EC5D5479A5E1554F7BA582302C7CA59E38357DA5B03D3B7FA5DB4E4A80A5BF444182A5D9524C83A5B3413D84A5FF5F5986A5D94F4A88A5CA4945
88A5CA49458AA5AF3F3B8CA5D64C488DA58F312F8FA5691D1F90A5972F3091A5AB393892A589272A95A5A53A3896A677242597A683292999A5983031
9AA6A637369BA6CB4B469DA5D8594F9EA6DB504B9FA5B0413DA1A6B94640A2A5CD5049A4A5CC5E50A5A5C5584CA7A5D36655A8A5F9856BAAA5D1765D
ABA5DE8265ADA6E89C74AEA6F69975B0A5C96452B1A5B65D4CB2A5C36451B4A5CF6956B5A5CC7059B6A5D7725CB8A5D28163B9A6BB775ABBA6DC926D
BCA5D48666BDA6C17C5EBEA5A96950C0A5DC8667C2A5CA6C57C3A5B25A4AC4A6CA6453C6A6BF6250C7A5AD5848C9A6C2574ACAA5BE5449CCA5802A2A
CDA5752626CEA6892F2DD0A5913130D1A6882E2DD3A5A43B38D4A6712625D6A59B3634D7A5882F2DD9A5682021DAA56E2223DBA66B2021DDA5762626
DEA6641D1FE0A5732625E1A5772727E2A5652121E4A55F1D1EE5A65D1C1DE7A67D2B2AE8A56F2725EAA56D2524EBA55D201FEDA5591C1DEEA55B1E1E
EFA5702826F0A58A3C34F2A5844F3DF4A67E503DF5A56E3B2FF6A5602D26F8A54B241EF9A652231FFBA6582923FCA5592A23FEA5582A23FFA5522620
00A7C0564A02A7C1564B03A7BD544904A7BB534906A69C443C07A7923A3509A7AF453F0AA6C8524A0BA7C750480DA7D75C510EA6CF4E4810A7F16559
11A7E1595112A7C0494314A7B8444015A7BB474117A7BD454118A6C84A4519A6D44D491BA7E755501CA7B7403D1EA6D44D4820A6CB4B4620A7D9504B
22A6F96F6024A7FB635A25A7F35D5526A6D7554D28A6E3554F29A7D64E492BA7A534352CA6912B2D2EA69D2E302FA7A8353630A7A9373732A7B83C3B
33A7B83F3D35A7AC3B3936A7932F2F38A7E5554F39A7932C2E3AA7CD48453CA7E956503EA7AE3A393EA7AE3A3940A7D34F4941A7CC4C4643A7E1514D
45A7C4444146A7CA464347A7EA585149A6D84F4A4AA68C2C2D4BA77923254DA79E30324EA7B2393950A7FB6D5F51A7FF726253A7FF6F6254A6FF7465
55A6F9896D57A6EE7F6659A7F482695AA6FF9D7B5CA7F9866B5CA7F9866B5EA7F17A645FA7D0635361A6F57D6662A6FC7D6764A7FF806B65A6F58168
66A7FF6F6268A6FF6F616AA7FF826D6BA7FF7E6A6DA6FF876E6DA7FF806A6FA7FF6D6071A7DC615472A7C8544A74A7E8615675A7F1635876A7F26358
78A6EE5D5479A6E0554E7AA7E859517CA7D7524B7DA7CD4D477FA6BD454180A7EB5C5382A6C54A4583A68B343085A6D44C4886A7B7413E87A7C44542
89A6CE48458AA7DB4E4A8CA7D24C478DA7B03F3C8EA7B4413D90A7C1454192A7AA3B3993A6A6353594A79F323395A7922F2F97A77A252698A7792225
9AA7E5534E9BA6CB4B469DA7C848449EA7D04B47A0A6C44743A1A7D2504AA3A6F86B5DA3A7DA584FA5A7EF6D5DA7A7DD6757A8A7FE7362A9A6FF886E
ABA6E28567ADA7CC7B5FADA7CC7B5FAFA6D87960B0A6C76754B2A6C86050B4A7C65C4EB5A6CF6F59B6A7E58065B8A7D0755CB9A7DA8C6ABAA6CF8464
BCA7CC8664BDA7BF7D5EBFA7DF8868C1A7AC5E4BC2A7C56854C4A7CE745BC5A7D76B58C6A7DB6B59C7A6AF5547C9A7C2564ACAA7B3453FCCA7832B2A
CDA7882D2CCFA67D2A29D0A77E2929D2A7832829D3A7892C2CD4A7802929D6A757181AD7A7611A1DD8A7691D1FDAA66D2022DBA66B2021DDA76A1F21
DEA7611D1EDFA755191AE1A755181AE3A75E1A1CE4A759191BE5A65D1C1DE7A7641E1FE8A7631E1FE9A756191BEBA6652222EDA7652221EDA7652221
EFA780332EF0A7834639F2A780523EF3A776503BF5A765342AF6A6532420F8A6522B23F9A7542721FBA7522520FCA6532721FEA7582822FFA7552721
00A8BA534801A8BB534903A8B8514704A8B34E4506A8A94A4107A8903D3609A89B3E390AA8C14E460CA8C850480DA8EF65590EA8D9564E0FA8DB584F
11A8C64D4613A8C44A4414A8C3494415A8D3514A17A8B5423E18A8AD3C3A1AA98B292B1BA8BA433F1DA9CE4B471EA8CE4A461FA8C8454321A8B3403D
22A8BF474224A8E3564F25A8EF5C5426A8E65A5228A8E1575029A8D150492BA8AB36372CA8A736362DA88C2B2C2FA89F303230A8AC393832A89F3534
34A899343235A8B23D3B36A8B83E3D38A8C3474339A89D32323AA8C345423CA8FA5D573EA8952E2F3FA8EA524F40A8F05A5442A8CF4B4743A8BB4340
44A8CC484546A8A3353548A8D24E4949A8BC3F3E4AA8952C2E4CA87821244DA8A632344EA89F333350A8FF6C6152A8E1564F52A8E1564F54A8F6705F
55A8F97F6857A8FF8E7158A8E57E645AA8F181675BA8FF8F745DA8EE725F5EA8FF8A6E5FA8DA6D5A61A8F9706062A8EC735F63A8EB705E65A8ED5D55
67A8EB595268A8F5665A6AA8E56B5A6BA8FF6F606CA8F164586EA8E35E536FA8F66B5D71A8EC625772A8E85D5373A8D9584F75A8E35D5377A8D2544B
77A8D2544B79A8E05F537BA8CE524A7CA8CC534A7DA8BD4A437FA8E65C5380A8D2514A81A8E3595183A8D9584F85A8BD464186A8BE434087A8C74743
89A8C344418AA8AB3B398CA8E2504C8DA8C846438EA8892A2B90A88B2C2C91A899353393A8A5383694A89A303196A880282997A888282A98A8772425
9AA8E7554F9BA8CD4B469DA8B5423E9EA8BA413E9FA8DD534CA1A8E65B52A3A8D4524BA4A8FF6C60A6A8D0574DA6A8D0574DA8A9FF7F6CAAA8D9705B
ABA8F17D65ACA8FF9476ADA8EB7F66B0A8F99272B0A8F99272B2A8BD5649B3A8AC5044B5A8E77560B6A8FF9B7AB8A8D57A60B9A8E9906EBBA8F7A179
BCA8DC906CBDA8D78566BFA9BC7057C0A8C5765BC2A8D36A57C3A9CC5A4EC5A8D36152C6A8D46253C7A8BC5448C8A8BE594BCAA89D3F39CCA8822A2A
CDA8973131CEA88F302FD0A87B2828D2A85E1A1CD3A8631C1ED5A8651C1ED6A84A1516D7A857181AD8A85C1A1CDAA8521618DBA8631B1EDCA8631C1E
DEA8742425DFA85A191BE1A8651C1EE2A85E1A1CE4A85A191BE6A8611E1FE7A85B1C1DE9A84F1618EAA8501718EBA8511819ECA8612221EEA8692624
EFA879342DF1A88E5441F2A87D533EF3A880543FF5A8663229F7A8562A23F8A84F2720F9A8562822FBA8562822FCA8532721FEA8522620FFA851241F
00A9B8504702A9A7494003AAA74A4104AAAA4B4205A9AF4D4307AAA1463E09AAA9433D0AAA9B3C370CAAE55E540DA9C44F470EAAE65C5310AADE5C52
11A9E1595113AAD4524B14AACD4F4915AAE3585117A9CB4D4718AAD7534C19AABC45411BAAB43C3B1DA9CE4B471EA9CF4C471FAAB7413E21A9D54F4A
23A9E6565023AAC2474225AABE454126AAE9575128A9EE5D552AAABD47422AAABD47422CAAAD39382DA9A333342FAA98292D30AA92282C32AA87282A
34A9BB3F3E34AA99333237AAB13D3B38AA8F2D2E39A99830303AA9922F2F3CA9B8403D3EAA8123273FA9AB3A3840AADC504B42A9AB3D3A43A9CC4B46
44A9B03D3A46AAB33B3A48AAF85C5549AAD246454AAA93292C4CA9A831344DAA9D2D304FAABD434050A9D9524C51AADE544D53AAFF665D54A9FF7968
56AAFF8E7357A9F3826858AAFFA07E5AA9EA7E655BAAEC735F5CAAEE6F5E5EA9FF7A6660A9C55C4E61AAF7726162A9FF856E64A9C84E4765AAD1524A
67AAE4625568AAFD6F6069A9EE6A5B6BA9F35F566CAADB534C6EAAE2544E6FAAFF635B71A9D3564C72AAF25B5474A9EA625675A9FF746577AAFB6058
78AAFF6F6379AAFF74657BAAD7554D7CAADE544D7DAADA524C7FAAC84A4580A9CD4C4781A9E2554F83AAD2544B84AAC54B4586AAAE3F3C88A9B53F3D
89A99E37358AAABA413E8CAABA403E8DAABE44418FAAB13E3B90AAAE3E3B91AA98323193A9A3383695AA80262795AA80262797AA80252798AA8C2B2C
9AA9C448439BA9C645429CA9CF4C479EAA872B2B9FA9DE514CA1A9FF6159A2A9E45650A4AAD6504AA5A9DB5A50A7AADE5950A8A9FF7F6CAAA9EF7762
ABAAE16557ADA9F08167AEAAD16D59AFA9E47F65B0A9FE9474B2AACB725AB3A9C96151B5AAC85D4FB7AAE87761B8A9C37058B9A9C37B5EBAA9C97E60
BCA9E98B6BBDAADD7D63BFA9BC7057C1A9D3715BC2A9BF6451C3AAC04F46C4A9C15549C6A9BA5448C7A9CA5E50C9A9C8594CCAAAB2453FCCA9B6433F
CDA9832D2BCFAA6D2122D0AA691D20D1A96D2022D3A958171AD4A95D191BD6A956181AD7A95A181BD9AA5E191CDAAA611A1DDCAA55171ADDAA541719
DFAA57181AE0AA531719E1AA491416E3A9601A1DE4AA55181AE6AA531719E7AA471416E8A955181AE9A95D1A1CEBA94B1718EDA9682523EEA96B2926
EFAA854639F0AA945241F2A9875B44F4A9734033F5A96F312AF7A9552D24F8A95B2A24FAAA542B23FAA9542922FCAA572B24FEA9562822FFA9532721
00ABA74A4101ABAB4B4203ABA5483F04ABA4473F06AB9B443C07ABA2463E08AB983F390AABA33E3A0CABE45E540DABD6584F0EABDB595010ABFA665B
11ABE8665912ABCC524A14ABDA554E15ABD5534C16ABE3585018ABD6534C1AAB7A24261BAB8326291DABB9433F1EABB8423F1FABDB504B21ABB8413E
22ABC0454123ABBD454125ABCA474426ABB03B3A28ABFE685D29ABF664592BABB2403D2CABAC38382EAB9D30312FAB7A222531AB932B2D32ABA13233
33AB8A2B2C35AB8D2D2D36ABA2363538AB98323139AB8E2D2E3BAB932D2E3CABB23A3A3DAB7C24263FAB85242840ABB13B3A41ABE4544F43ABC44743
45ABC9444246AB8B292B47ABBD423F48ABCD47454AAB95282C4CAB7C20244DAB8323274EAB9B2D3050ABE8595151ABF95F5753ABD5504A54ABFF7465
55ABFF806B57ABF97E6758ABFF836D5AABFF7F695BABFF886E5CABF476625EABF476635FABDB6B5960ABE6695A62ABF77C6664ABFB6C5E65ABF66B5D
67ABFF766568ABCF554C6AABBD46416BABDB534D6CABE759526DABD44F496FABE2554F71ABD64E4972ABB7423E73ABCC4B4675ABE3544E76ABD9504B
78ABE9595279ABFF675E7AABE659517CABCD4C477DABE4564F7FABD8514B80ABDC534D82ABDD554E83ABEA635784ABBB474186ABAF3F3C87ABC84A45
89ABC446428AABB33F3C8CABCF4C478DABC54B458FABAA3E3A90AB95323192AB97313193AB942E2F94AB8B2C2C96AB76232497AB75222499ABE35750
9AAB9F38359BABA83C399DAB8C2B2C9EAB952D2EA0AB9A3634A1ABB13E3BA2ABDC514CA4ABD74F4AA6ABD7524BA7ABC74B45A8ABCC4F48AAABE26155
ABABF46E5EACABCB6151AEABE57962AFABD8755DB1ABEC896BB2ABE9896AB4ABD15E51B5ABB75246B6ABE96859B8ABD36856B9ABFF9071BBABD6795F
BCABCD735BBDABC57159BFABC46C56C0ABBF6451C2ABAE5044C3ABBE4943C4ABC34A44C6ABC95048C7ABC55C4EC9ABDD574FCAABB2443FCCABAC423D
CEAB762A28CFAB6C2022D0AB681E20D2AB611A1DD3AB651B1ED4AB5E191CD6AB601B1DD7AB5B1A1CD9AB6B2021DAAB661E1FDBAB611D1EDDAB611C1E
DEAB531719E0AB5B191BE1AB531719E3AB59191BE4AB511718E5AB57181AE7AB4A1517E8AB4E1618E9AB4D1618EBAB6A2624ECAB722B28EEAB89483A
EFAB743D31F1AB875842F2AB855842F3AB8B4D3DF5AB511E1CF7AB542822F8AB552F25FAAB4F2B22FBAB542D24FCAB552C24FDAB542B23FFAB572B24
00AD9A443C01AD9F453D03ADA4473F04ADA2463E05ACA3463E07AC9F453D09ACAA453F0AACB44A430CADD3574E0DACE65D540EADE35E5410ACF06056
11ACE65D5313ACDB584F14ACE45D5315ACEC5D5417ACE0575018ADF05B541AAC8A282A1BAD87292A1CACAE3C3A1EACB7423E1FACC5464321AC8B292B
22AD9C303124AD952F2F25ADAD3B3926ACBF434028ADCF4D4829ACE159502BACD8574E2CADB43F3D2DADA234342FADA2343431AD9D313231AC972D2F
33ADB33E3C34ADB83D3C36AD99323237AC94303039ADB6423E3AADB6413E3CAD9730303EAC8E2D2D3FAD81222640AD8B282B41ADBC434043ADDD504B
44ADB43D3C46AD8F292C47AC982D2F49AC88282A4AAC7C20244CAC771F234DAC761F234EAD7F242750ACFF6A5F51ACD74F4A52ADEE5C5454ADF9655A
55ACF1715F57ACFF7A6758ACDB67575AACFF856F5BADF875625DACF86A5D5EACF47C655FACDB6E5A61ACFF7D6862ACFF6E6164ACF9675C65ACEF6559
66ADD4504A68ADE357506AACDF544D6BACD34F496CADDF554E6EACEC5B536FACD14D4870ACCF4D4872ACDA504B73ACD34F4975ACC5484376ACD8504B
77ADE6565079ACEB5B537BADC749447CACD54F497EACDE544D7EADC4484380ACD14E4882ACE1575083ACD4564D84ADE5575086ACB3413D87ACC14541
89ACCD49458BACCB49458BACCB49458DACE659518EACDF5C5290ACB23C3A91AC9E373593AD852A2A94AD80252796AC80262897AC73232498AC8D322F
9AAC9E3A369BACB1423D9CAD9B35339EAC802728A0AC9C3533A1ACB33E3CA2ADA63A37A4ACC24541A5ACCB4A45A6ACA83E3AA8ACDD584FA9ADBB4741
ABACC34D46ACACE46256AEACE97761AFACD1735BB1ADEB7B64B2ACE58065B4ACE3715DB5ADD16856B6ADC1564AB8ACD55C50B9ADE45750BBACFF9172
BCACE88669BEACD06C58BFADE6705DC0ACDF755EC2ADDA5D52C3ADD66052C4ACAB3E3AC6ADBD5247C7AD963834C9ACA73B38CAADB0433DCCACAE463F
CEAC953331CEAC953331D0AC702123D2AD621A1DD3AD58171AD5AC6E1F22D6AD702424D8AD762325D8AD762325DAAD6F2323DBAD6F2323DCAD57181A
DEAC56181AE0AC59181BE1AC481416E3AC5A191BE4AC501618E6AC4F1718E7AC54191AE8AC4D1718EAAC5F2020EBAD81332EEDAC7A3A31EEAC824739
EFAD7E4638F1AC966149F2AC965A46F3AC70382EF5AC4B1E1BF7AC592A23F8AC603027F9AC5C2F27FBAD5F2F27FCAC512D24FDAC4F2B22FFAD4F2C23
00AEA4473F01AEA5473F03AEA2463E05AEA2473E06AEA3463E07AE9A433B09AE99403A0AAE963B360CAED959500DAED0544C0EAEDB595010AEEB5F56
11AED1574D12AEE15C5214AEEA5B5315AEDB574F17AED14D4818AECA4B461AAE83282A1BAE7924261CAE7824251EAE8426281FAE86282A21AE8D292B
22AE952E2F24AE80252725AEA2343427AEBF454127AEBF45412AADD34C482BAEA437362CADB43F3D2EADA134342FAEA7353531AEA7373632AEC14140
33AEB33D3B35AEB23C3B36AEAF3B3A37ADA9393839AEB83F3D3AAE9C35343BAEBC413F3DAE8A292B3FAE8C292B40AE942C2E42AECA494543AEC64643
45AE9E2F3146AE8D272A47AE8E292B48AE912B2D4AAE8524284CAE8021264DAEA12D314FAE78222550AE89292B51AECA434253AEF65E5754AEEB6156
55AEF46F5F56AEE0615458ADE66B5B59AEF0705F5BADF875625CAEFE75635EAEED816760ADD55F5261AEC5504762AEE95D5464AEE3585066AEE3564F
66AEE3564F68AED24E486AAEDE534D6BAED34F496CAED9524C6EAED04E486FAEC94B4571AECD4C4772AEA63C3974AECE4B4674AECE4B4676ADCB4B46
78ADE0585079AECB4B467BAEBA423F7CADCE4B467EAEE4534E7FAEBD454180AEDB544D82ADD9524C83ADE15C5285AEB9433F85AEB9433F87ADAD3E3A
89AE9230308BADD44B478BAEE6544F8DAEE35D538FAE99323190AEC1474292AE9A313192AE9A313194AD80252796AE8E2D2D97AEB9403E99AEE55B52
9AAEE657509BAEC64B459DAEE1544E9FAE912E2E9FAE912E2EA1AE8C2B2CA3AEB4413DA4AE973633A5AE9A3634A6ADDE544DA8AEB5443FAAAEA9443D
ABAE9F3B37ACADE35D53AEAEFF7666AFAEF77B65B1AECE6755B2AEFF866EB3AEEF8268B5ADD16856B6AEA64A40B8AE9B3A36BAAED46052BAAED46052
BCAEE16D5BBEAED16554BFAED06052C1AECD544BC1AECD544BC3AED96756C5AEAE4C42C6AE993734C8AE6A2222C9AE802A2ACAADB0433DCCADD1544B
CDAE7F2828CFAE621B1ED0AE59181AD1AD59181AD3AE5D191CD4AE681E20D6AE6F2223D7AE581C1CD8AE691F21DAAD6F2323DBAE672020DDAE58181A
DEAE521619E0AD541719E1AE511718E2AD4F1618E4AE54181AE5AD4C1617E7AE5D1F1FE8AE622120EAAE83342FEBAD81332EEDAE8F5240EEAE88493A
F0AE814D3CF1AE714334F3AE823E34F4AE4F1E1CF5AE5A2C24F6AE552A23F8AE582722F9AE52241FFBAE572621FCAE592923FDAD5A3127FFAD4F2C23
00AFA3463E02B09A433B03AFA2463E05AF9B433C05B099433B07AF9D443C08AF99433B0AAF973D380BAF9F3F3A0CAFC44F480EAFC8504810AFDA584F
11AFE75E5413AFC74E4714AFD2504A15AFE5585117AFC1484318AFC64A451AAF9934331BAF7B25261CAF892A2B1EAF902E2E1FB0952E2F21AF963030
22AFA5373624AF88282A25B09D313227AFB13A3A28B0BA3F3D29AF9E33332BAF9A31312CAFA135342DAF9C32322FAF962E2F31AFA3323332AFAF3B3A
34B0D14A4735AFB43F3C36AFB8403D38AFB53E3C39AF7C27283AB09C33333CB0992F303DB088272A3FAF952F2F40B087292A41AF8B292B43B0B43D3C
45B0A5363646B07C212547AF84222749AF912A2C4AAFA233334BAF761F234DB08724284FAF8B282B50B08C292B51AF9E333352B0C8494454AFFE7463
55AFE96F5D57AFF96D5E58AFFF816F5AAFE1705C5BAFF279645CAFEE6C5C5EAFFA886C60AFE8685961B0E55C5363B0DF5D5264AFE2595065AFE0554E
66B0D44D4968B0BB423F69AFCB47446BAFDB534C6DAFD44F496DAFD44F496FAFEA575171AFCD4A4672AFCA4B4673AFA33C3875AFF25B5477AFFC5F58
78AFDC544D79AFD250497AAFD04E487CAFE2554F7EB0E95A527FB0E1574F80AFE5615581AFF25E5683B0DD595084AFC94B4686AFA73C3988B0A63B38
89AFA939378AAFC246428CB0C9574C8DB0CC544B8EAFA2383690B0A73A3891AFAC393893AF9B313294AF80252795B085292A97AF99333299B0D24F49
9AB0CE4D489BAFC148439DAFF760589EB0F35B55A0AFBD4340A1AF9F3735A3AF9D3A36A4B08B312FA5AFA53C38A7AFE6554FA8AFF15D55A9AFCA4E47
ABB0B34740ACAFCE4B47AEAFF86057AFAFE05D52B1B0FF7A67B2AF9B493EB3AFA14E41B5AFE4715DB6B0E26858B7AFC7534AB9AFD3594EBAB0CC6051
BCB0BC574ABDB0BE5147BFAFBF574AC0B0CA4C46C2B0BB5448C3AFC3544AC5AFB6433EC6AF993633C7AF7D2B29C9AFA23936CAAFAC433DCCAFC34B45
CDAF8E2E2ECFAF671C1FD0AF631A1DD1AF5A181BD3AF641E1FD4AF752224D6AF812A2AD7AF621E1FD9AF611C1EDAB057181ADBAF631E1FDDB057181A
DEAF4B1516E0AF57181AE1B05C1A1CE2AF58191BE4AF4C1617E5AF521819E7AF5E1F1FE8AF612221EAAF8E4137EBB098493DEDAF8C4E3EEEAF8F5040
EFAF8D5944F1B08B4639F2AF7C4034F3AF642824F5B0523227F6AF51231FF8AF50211DF9B051211EFAAF5E2924FCB05E2823FDAF552520FFAF5B2B24
00B0A3473F02B19D433C03B198423B04B19A433B06B19C443C07B09D453C09B1A749400AB1A4483F0CB0A03E390DB0CD534B0FB0D6564E10B0D1534B
11B0E95E5512B1CD524A14B0C44E4616B0CB4C4717B1D9534C18B0CC4B4619B1B03E3C1BB1AC3E3B1DB18F2B2D1EB0932F2F1FB1892A2B20B17F2427
22B1AD3A3923B1AA3C3925B09D313226B08C2B2C28B1952E2F2AB0A436352BB0A034342CB19A31312DB09E33332FB19C313130B19F313232B1AB3737
34B1BB3E3D35B1CD464436B1B33D3B38B1A6383639B1B73E3C3BB1A035353BB1A035353DB18127283FB18F292C40B1B73C3B41B1922D2E43B0B43D3C
44B1A1373546B17D222547B17C212549B1711D214AB195292D4CB18222264DB18D2A2C4EB1922D2E50B08C292B52B0C8494452B1EB555054B0FF7E6D
56B0EF6F5E56B1FD756358B1D860535AB0F682695BB1FF7F695CB0F973625EB0FF8A705FB0DA705B61B1D3504A62B1E0564F63B0DF5D5265B1B7423E
67B1B83D3C68B1B63B3B6AB1B93E3D6BB1D6544C6DB1FA62596DB0F95E576FB0A4383671B1C7484472B1D2484573B1C7464375B1B23D3B76B0EE5952
77B1FB5E5779B0CF51497AB1F460577CB1DC574F7DB0D8534C7FB0E1574F81B1DF544E82B1E3564F83B1F45D5685B0CD4A4686B0C5484387B0B7423E
88B1C647438AB0F25A548CB0C9574C8DB1C94F478EB099353390B1B53E3C91B09E343492B1922F2F94B0892A2B96B1902F2F97B071242498B1AB3D3A
9AB1BC4A439BB0A23A379DB0D8524B9EB1B6433FA0B1AA413CA1B0D04C47A3B19B3935A4B17E2E2BA5B0C84844A7B1DF5D52A8B1DB5B51AAB1813C33
ABB1983C36ACB0983834AEB1B94540AFB0C84C46B1B1DB5E52B2B1C45E4EB4B1AB483FB5B1C0574AB7B1C9544AB8B0E16757B9B1CF544BBBB1CA594D
BCB1BD594BBEB1AB473FBFB1BA4942C1B1BC4842C1B1BC4842C3B1BC4F45C5B1A23C38C6B0B5413EC8B19B3634C9B185302DCAB1A23D38CCB1953030
CDB1691E20CFB15C181BD0B0651B1ED2B16C2021D3B1792627D4B1641D1FD6B0822829D7B1511618D9B15E1A1CDAB159181BDBB0641C1EDDB057181A
DEB04E1618E0B05D1A1CE1B05C1A1CE2B057191BE4B1601E1EE5B15F1E1EE6B1712525E9B19B4C3FEAB18B4338EBB098493DEDB18E4A3CEEB0A15F4A
EFB07F4A3AF1B178382FF2B159211FF4B0582521F5B1441F1BF6B1471D1AF8B14C1F1CF9B051211EFBB153221EFCB151211EFDB05B2823FFB050221E
00B299433B01B297423A03B29C443C04B29F453D06B2A7494007B2A5484008B2A2473F0AB29E463D0BB2B14A420DB2983B370FB2B5464110B2BC4843
11B2C64D4612B2E05B5214B2ED5E5516B2C44B4517B2C44B4518B2DE574F1AB29E36351BB2B9423F1DB2922E2F1DB2922E2F1FB2A73A3821B288282A
22B2952D2F24B2BB434025B2B03B3A27B29C323228B2922C2E2AB2922C2E2BB29E31322CB2962F302EB28D292C2FB2942C2E31B28B292B32B37F2226
33B2A8333535B2AB383836B2C13F3F37B2B63D3C39B2C243413BB2B53E3C3CB2A037353DB29D34343FB29B2E3040B29D313241B29A303143B29B3132
44B2B33F3C46B289252947B27B222549B27C20244AB2721E214CB293272B4DB2A431334EB2A8363650B28D282B52B2A83A3853B2DD514C54B2FF6D60
55B2FF736357B2F3716059B2D7645559B2D764555BB2F875635DB2FF7C685EB2FE856C5FB2FF826C61B2E0554E63B2F65E5664B2C64A4465B2A73A38
67B3AD3D3A68B3AA3A3869B2EA534F6BB2EF5A536CB2E85C536EB2D14E486FB2E1534D71B2DF514C72B2C5474373B2D74C4974B2C1424076B2C24341
78B2E4595179B2E058507AB2E357507CB2E45A517DB2B3413D7EB2CE4B4680B2ED5A5381B2F25E5683B2DC514C84B2BF474286B2A23B3788B2C04642
89B2E1564F8AB2FF76658BB2FF806B8DB2DE5C528EB299363390B2AC3D3A92B2842B2B93B296313094B2AE383896B2A7383797B29B353398B2B2413D
9AB2BB49439BB2B845409DB2C049439EB2FF645B9FB2DB6053A1B2DB5B51A2B2BB5348A4B29E3F39A5B2B74540A7B2DC5E52A8B2DA6355AAB2CD6353
ABB2C05147ACB2C35449ADB2BC4B44AFB2C64A45B1B2DE6858B2B2D56655B4B2DD564EB5B2A53F3AB6B2AC433DB8B2B14D43B9B2CE5A4EBBB2EA705E
BCB2DF6355BEB2C96151BFB2853A32C1B2B64942C2B2D25A4FC3B2B54942C5B2BC4541C6B29D3735C8B29E3634C9B2953934CAB2963935CCB2661E1F
CDB2601A1DCFB26C1D20D0B2621B1ED2B2691F21D3B2671D1FD5B26E2122D6B26A1F21D8B2631B1DD8B2631B1DDAB256171ADCB256191ADDB25B1A1C
DEB2531819E0B2611D1EE1B2782727E2B2682222E4B3742726E5B2571D1DE6B2702826E9B2894136EAB28A4438EBB2A95C4AEDB28A473AEEB2875440
F0B2773B31F1B27C342EF3B25B2521F3B25B2521F5B251211EF6B24A1E1BF8B2451C19FAB24C1E1BFAB24C1E1BFCB25A2521FEB251211EFFB250211E
00B49D443D02B4A7494003B3A4473F04B49D453D06B39F463E07B39F463E08B39F463D0AB3A3473F0BB3B04C430DB3D1574E0EB4C14F470FB3A03D39
11B4B7484213B4D8584F14B4E15B5215B4D8534C17B3BF494318B3EB5B531AB4A236351BB3882B2C1DB38B2A2C1EB3B9423F1FB4B43F3C21B4933030
22B38A2A2B24B489282B25B3B23C3B27B3A5363628B4A436362AB3922D2E2AB4BF44412CB4A132332DB39A2F312FB48F262A31B4992F3032B4812327
33B47B212535B3B4393A36B3A3333438B4AC393839B3C048433AB4E85E543CB4BA403E3DB4B43C3B3FB3A0323340B4952F2F41B3A8363643B493292D
44B3AC373746B4952D2F47B479222548B4962C2E4AB4771F234BB48122264DB48824284EB3DB4C4950B389282A52B49B303153B4BB3F3E54B3E95E54
56B3FF736357B4F6766359B4EF6F5E5AB3EF6E5E5BB4FF7E6A5CB3E6695A5EB3FC73625FB3FE7A6661B3BD444062B3A1363563B49A323265B3973131
66B4C0444168B3AA3A386AB4C947446BB4BC413E6CB3E1554E6EB3D8504B6FB3E0524D71B3C3444172B4D64F4A74B3D04B4775B3D94F4A77B4B83E3D
78B4DD524C79B3D9544C7BB4D04F497CB3EB5C537EB4BB46417FB4A63D3980B4BA454082B3CC4D4783B3C34A4485B3F6605786B3C0494387B3B64740
89B4E263568AB4FF78678CB4EA5E558DB3FC645A8EB3D54D4990B3CB4A4591B4CC474493B372242494B37B262796B4A7393797B3B6403D98B3F06056
9AB4B1403D9CB4BA46419DB4B745409EB3E357509FB4DE6958A1B3D96756A3B4D9725CA4B4CC6F59A5B3BC4F45A7B4CD6453A8B3F37B65AAB3B85649
ABB3DD6255ADB4E05C52AEB4B1433EAFB4C54D46B0B3C64C46B2B4C24A44B4B4D24F49B5B4FF7364B6B3B34B42B7B3DA6254B9B3C3594CBBB3D46052
BCB3D35F51BDB3C45C4DBEB4CF6F59C1B3A6443DC2B3A3433CC3B3AE463FC4B3D2534BC6B47D2527C7B4AC3B39C8B4B7413ECBB4762425CCB35F1B1D
CDB44C1517CFB356171AD0B3631B1ED2B3671E20D3B4621B1ED5B3682021D5B3682021D7B458191BD9B35F1A1CDAB45A191BDBB3691F21DDB35A191B
DEB35F1C1DE0B3621F1FE1B4632020E2B37A2828E4B486322FE5B3772928E7B498433AE8B39C483DE9B39B4F41EBB38D4439ECB394483CEEB3925643
EFB37D4537F1B455211EF2B356201EF4B44E231EF5B44A1F1CF6B4542420F8B453231FF9B44E201DFAB3421B18FCB34A1E1BFEB3592420FFB44C1E1B
00B5A4483F02B59E463D03B59E463D04B59F463D06B5A0463E07B5A2473E09B5A0453D0AB5A3463E0CB5AB49410DB5C4544A0EB5C8544A0FB5C44F47
11B5BE494412B5D5564D14B5D4554D15B5CE504917B5C54C4619B5B5464019B5B546401BB58D2C2D1DB5932F2F1EB598303120B59F353421B5B6413E
23B59B303123B59B303125B5912D2E26B59B323228B58C2F2E29B5C847442BB5BA3F3D2CB5A435352EB58227292FB576212330B5922D2E32B5912D2E
33B57A242635B58A262936B5A5323437B5BB3C3C39B5BF42403AB5D74D493CB5A334343DB59730303EB5942C2E40B588292A42B58A252943B5802226
44B59B2E3046B58C282B47B5932A2D48B58327294AB57A21254CB5741F224DB5A233344EB59F343450B5E4524D51B5A2313353B5C0403F54B5F25A53
55B5B83E3C57B5F2665A58B5F1675A5AB5FF79685BB5EE695B5DB5F571605EB5F5625860B5F97C6660B5F97C6662B5A0343464B5AD3B3966B5BC4340
66B5BC434068B5B83F3D69B5D049466BB5B73D3C6DB5B03D3A6EB5C749446FB5EA575171B5E0534D72B5F0595373B5DB514B75B5FF605976B5E3524D
78B5F6615879B5DD5E527AB5EF61577CB5DE59507DB5F663597FB5EC595280B5DF544E81B5C3494383B5D2514A85B5D15B4F86B5B94F4588B5D5564D
89B5D65F528AB5FA6B5E8CB5E4544F8DB5C645428EB5A9393890B59F373591B5B43D3B93B5BA3D3C94B592313096B5AF383897B5D74B4898B5FF6D61
9AB5BE48429CB5AA463E9DB5B34A429EB5BB53489FB5CB6352A1B5EF7863A2B5D9755EA4B5DE7A61A5B5E76C5BA7B5E06F5CA8B5D86455AAB5CB6252
ABB5C3554AADB5A5463DADB5A5463DAFB5A3413BB1B5B34841B2B5C64B45B3B5AE403CB4B5AA3E3AB6B5EA7C64B8B5D56E59B9B5CE6C57BBB5E9735F
BCB5D36555BEB5CE6855BFB5E06B59C0B5EE7A64C2B5D66253C3B5A7453DC5B5B7433FC6B5702223C8B5E75851C9B4AF463FCAB59E3835CCB5661E20
CDB56B2122CEB5611D1ED0B5802829D1B5712424D3B5611B1DD5B56D2223D5B56D2223D7B5501618D9B5611C1EDAB55B1A1CDBB5651D1FDDB4611E1F
DEB5712424DFB5792928E1B5822F2DE2B5762B28E4B59B4139E6B5A1423BE7B5934339E8B58E473AEAB58E463AEBB579372FEDB58D463AEEB58B4C3D
EFB5894137F1B5642824F3B55B362AF3B55B362AF5B549201CF6B550221EF8B453231FF9B55B2622FBB54D201DFCB552211EFDB54B1E1BFFB5431B19
00B69F463E01B69F463E03B7A2473E05B6A2473F06B69E453D07B79B443C09B7A74A410AB69F463E0CB6AF4E440DB6C7574C0EB6D45B5010B6B34741
11B697383513B6D5554D14B7D3544C15B6C64E4717B6BB484219B7BC444119B6D04E491BB6922F2F1CB69330301EB686282A1FB69A313121B69C3333
23B6B23D3B23B7BA403E25B6922E2F26B79E333328B7C2464229B6B9403E2BB7AD3B392CB7AA3A382EB6A235352FB6A6363631B7A9353632B6B73B3B
33B69E303134B678222436B7AA333537B69C2F3139B7AD39383BB7B83B3B3CB79D32323DB79C30313FB7751F2340B68E282B42B685232743B67E2125
44B789242846B68A262947B687252948B78B292B4AB7922D2E4CB68122264DB6AA37374FB6A6363650B7912B2D52B6B1373853B7A1313254B7C14240
56B6EC595257B6FF6C6258B6F260575AB7FB63595CB7FF665C5DB7F9675B5EB7FA63595FB6F85D5661B7F8625963B6A6353564B7A7353565B6AD3C3A
66B6AE3B3968B6AC3C3A6AB7AE37376BB77B22256CB69830316EB7AB39386FB6CB4A4671B6D54D4972B6E2524D73B7DA4F4A74B7BC444077B7D74F4A
78B6FD5F5879B7FC60587AB7CD4C477CB7D44F497DB7DB4F4B7FB6EF5B5381B6DF554E82B6E5585183B6E3615584B6E6655786B6D9605388B7D86153
89B6AF4D428AB6D3534B8CB7A438368DB7C546438EB7C7484490B6AD3D3A91B7B03D3A93B6A7363695B7A4373696B675252597B6BB413E99B6E05A51
9AB6F26B5C9CB6D962549DB7EB82679EB6DA715C9FB6B95649A1B6F37C66A2B7C66C56A4B6CF6A57A5B6C55A4DA7B6D05E50A8B6D86153AAB6FF7C67
ABB7D66E5AACB6CE6252AEB7E1735EAFB7BC5A4CB0B7DA6857B2B69E3F39B4B6A83F3AB5B6D1564DB6B6D66857B7B7E97460B9B7BB574ABBB6EA6A5B
BCB7EE7360BDB6CC6352BFB7D76053C0B6DF6355C2B6DB584FC3B7E46155C5B6A63D39C6B6892D2DC8B6B24740C9B6AA413CCBB78B2D2DCCB6942F2F
CDB68D2F2ECFB7862D2CD0B7822C2BD1B6852C2BD3B6722223D4B6691F21D6B6682121D7B64D1517D9B75E1A1CDAB756191ADBB66E2122DDB7963533
DEB6993634E0B69A3A36E1B6893530E3B69B3B36E4B6A7413BE6B68D4338E7B6964C3EE8B698483DEAB7994C3FEBB68F4439ECB67F3D33EEB7844036
F0B66A2926F1B65E2622F2B6744335F4B64B221DF5B651231FF6B64F221EF8B64C211DF9B64C201CFBB65C2723FCB6572520FEB650211DFFB64F201D
00B8A2473F01B8A2473E03B89F453D04B79D453D06B8A0473E07B8A74A4109B8B652470AB7AD4D440CB7BD554A0DB8BC55490EB8AD47400FB7CE574D
11B896363413B8AE413D14B8BC484316B8CD4F4917B897333218B8C34A441AB88128291BB88127291DB87F26281EB87C25271FB876232520B8822628
22B89C333324B7B2403D25B8C1444127B8BA413E28B8AE3B3A2AB8BC43402AB7BE42402DB8C644422DB8C644422FB8AF393930B89D333332B89F3333
33B7AB393834B782252836B87E222638B8D74C4839B8A734353BB8922B2D3CB89C2D303DB88727293FB86E1D2040B8691C1F41B8781F2343B8731E22
44B888232846B87D212547B788262948B88F2A2C4AB7922D2E4CB88A2D2D4DB8AC3B394EB8AC383850B88E272A51B8A3343452B79C2F3154B8C64643
55B7D74E4957B8EF595358B8F45B5459B8FF61595BB8E2564F5CB8DC534C5EB8EC595260B8CE4C4761B8E9575162B8E7524E64B89E303265B8982B2E
66B88A2A2B68B7D04A4669B89B2D2F6BB87E21256CB78A292B6EB88224276FB89A2E3071B8C9484472B8C3474373B8F55A5475B8CF494676B7E4544E
78B8E1534E79B8D6504A7BB8EB57517CB8D44D487DB8EC56517EB8DF514C80B7FF655C82B8E4575083B8DB5D5284B8E8675986B8FF746487B8EA705E
88B8DD65568AB89E39368CB7A438368DB8C64A458FB7A33B3790B8872F2D91B89D343393B8A3353594B8B13B3A95B8A2373597B8EA655899B8FF7765
9AB8F1705F9BB8F383699DB8FF896E9EB8FE816A9FB8F17762A1B8FF9074A3B8E67660A3B8E67660A5B8E56E5CA6B8D46454A8B7D1594EA9B8E06E5B
ABB8DD7A61ACB7C86955AEB8CD6D58AFB8CC6855B1B8C55F4FB2B8BC574AB4B8BC4C44B4B8BC4C44B6B8D05F51B8B7CE5C4FB9B8DD6A58BBB7D0584D
BCB8CB6151BEB8D36655BFB8DD6355C0B8EA6156C2B8C7554AC3B8CF5049C4B8CB5048C6B8BC4742C8B8AD3E3BC9B8B6433FCAB89B3835CCB89F3635
CDB78A2E2DCEB8752425D0B8872D2CD2B8782626D3B76C2021D4B8671C1FD6B8792727D7B7651E1FD9B8722525DAB8642020DCB7882F2EDCB8872F2D
DFB8B3433EDFB8B3433EE1B8A2423BE3B88A3530E4B89B4C3FE6B8A15042E7B899443AE9B892463BEAB8853630EBB89D443BECB7A15343EEB88D3A34
F0B86C2C28F0B86C2C28F2B8572923F3B7522621F5B749221DF6B8502520F8B84D231EF9B751241FFAB84E211DFCB7481F1BFDB84E211DFFB854231F
00B99F453D01B9A1463E03B99D453D04B9A1473F06BABB554907B9B7534809B9B452470AB9BF574B0BBADA65560CB9CE5E510EB9A6473F10B9B84A43
11B98E343113B99D3C3714B9B5464015B9BD494316B9C04A4418B99B35341AB98129291BB97F27281CB98D2A2C1EB987282A1FB9922D2E21B9932E2F
23B9A6363624B9A7363625B9AF3C3A26B9DA504B28BAC647432AB9B63F3D2AB9B63F3D2CB9E3534E2DB9CE48452FBAB33C3B30B9A0343432B9A43535
33B9AB393835B999313136B97B242637B9912B2D39B99E31323BB98B2B2C3BB98B2B2C3EB97D21253EB97D212540B96E1D2141B96C1D2043BA822226
44B9771F2346B97F212547BA85252849B98E272A4AB989282A4CB9C347434DBAD44D484EB98E2A2C50B9AC353651BAC0424053B9D84C4954B9EF5651
55B9E2544E57B9EA575158B9E0524D59BACF49465BB9FF665E5DB9E756505EB9E8575160B9E6565061BAF6635962B9ED595264B9932C2E65B97F2226
67B97F222668B98D292B69B98022266BB97C20246CB98021256DB97C21256FB9761F2270B993292C72B9C2444173BACC484575BA9D353476B9D54E49
77B9C3494479B9CD4C477AB9BA44407CB9D94D497DB9F359537FBAB7423E80B9E4544F82B9FF6D6183B9FF746384B9D8625486BAED705E88BAE7695A
88B9CA5A4E8AB9D1514A8BB9C246428DBAD962548FB9BB454090B9B9494292B9AA393892B9AA393895B9BB3F3E96B9CD4B4697B9F5695C98B9FE6C5F
9AB9FF806D9BB9FF7E699CBAFF76689EB9C3584BA0B9FF876FA1B9E76F5DA3B9FA7965A4B9F87A65A6B9DA5E52A7B9CA5A4DA8B9F36F5EAABAF27763
ABB9F28C6DACB9D16F59AEB9C86E57AFB9D8755DB1BACE6755B2B9CD6654B3B9BE5B4CB5B9D55F52B6B9CD5A4EB7B9DB6656B9B9D16454BBBACD6B57
BCB9C16150BDB9BE5B4CBFB9C34E46C1B9DA5950C2B9B74841C3BAB2453FC4B9A23C38C6B9B54640C8B9BE4C44C9B9BE4742CAB9B54640CBB9A73F3A
CDB9792727CEBA912F2FD0B9752626D1B9782627D3BA611A1DD5B96B1F21D5B96B1F21D7B9621D1ED9B9832C2BDAB988312EDBBA8F3431DDB9792E2A
DEB9973A35E0B9A5413BE1B9A0433BE3B99D493EE4BA9E493EE6B994443AE7BA9A4A3EE8B9974A3EEAB99C3D37EBB981322EECB98F4A3DEEB9722C29
EFB95B2320F1B9714435F2B948231DF4B9552621F5B95A2823F6B9572822F7B9532621F9B947211CFBB94F231EFCB94F221EFEB948201BFFBA53241F
00BBA4494002BBB4504603BBB9544904BBBA544905BAB8534807BBBF564B09BBDA65560ABBDA68580BBBD96C5A0DBBE3745F0EBAD96F5B10BBB94D45
11BB9C3E3912BB87322F14BAA33E3915BAC24D4617BAB5443F18BB882C2C1ABA8029291BBA7A26271DBA7925261EBB86282A1FBB912C2E20BBB13E3C
22BBAC3C3A24BBC8484425BA9E323327BBBC403E28BBC946442ABBA237362BBAAB39382CBAB93F3D2EBBD54E492FBBEE575231BABE423F32BAAA3938
34BBAF3B3A35BAB03C3A36BBA0363538BBB6413E39BBA334343ABB942D2E3CBBBD3B3C3DBBAE39383EBBA5353540BBA2353542BA671C1F43BB802528
45BB761F2346BA80222648BB9B2E3049BBA637364ABBF45C554CBAC548434DBAD44D484EBAC043404FBBB8423F51BBC5454253BBD24D4854BBA23936
55BBCA4A4557BADA514B58BAC848445ABAEC5A535BBBFF605A5CBBCF4C475EBBF658545FBBFF5E5861BBE6565062BACD4E4764BBE4544E65BA963030
67BB922C2E68BB751F2269BA721E226BBA7F21256CBB781F236EBB8121266FBA7D202470BB81212672BB8C272A74BBEE545075BBA1343477BBD54C48
78BBF9625979BBEB58527BBAA13A377CBBC44A447EBBD24F497FBBB3433E80BAEA585281BAE7575083BBEF6B5C85BBFF7F6A86BBEB6E5D87BAF07762
89BBB2423D8ABACC4B468CBAE860558DBAD962548FBBBE47428FBBBE474292BB9E373593BB99343394BA97333296BBAB403B97BBB8433F98BAEC5A52
9ABBE662569BBBD7514B9CBBE2544E9EBAFF7263A0BBDD5C51A1BBF86B5DA3BBEF6F5EA4BBDF6355A6BBD75F52A7BBE56155A8BBE66156AABBD66756
ABBAFF8E71ADBBD6765EAEBAE27F64AFBBD97D62B0BABF6652B2BBC35C4DB4BBE26658B5BBC15148B6BBDF6456B7BBC25F4FBABBCA6754BBBBCE6554
BCBBCB6855BDBAAE4F44BFBACE4F48C0BBC5554AC2BBC85149C3BBCA4F48C5BAC64F47C6BBC55F4FC7BBA7483FC9BBC84E47CBBBDD5B51CCBBA43C38
CDBA802929CEBB85292AD0BA862D2CD2BB551719D3BA611A1DD4BB651E1FD5BB5E1A1CD7BB712224D9BB5B1D1DDABB632321DBBB7C2B29DDBBAA423C
DEBB993D37E0BA994039E1BA8A3933E2BBA3493FE4BB9D453CE5BAAC5144E7BB96443AE8BAA0493EEABB742C29EBBA96433AECBB8C3C35EEBB682724
EFBB793D32F1BB502F25F2BB553227F3BB532E25F5BA532520F6BB48231DF8BA582822FABB592822FBBA48211CFCBA4C231EFDBA4D221EFFBA53241F
00BCB4504601BCBA544902BCB8544804BCC0574B06BCCE5E5107BCDA655609BCD96B5A0ABCDE735E0BBCE375600DBCE275600EBCE57D6410BCB24B43
12BC87333013BC8A323014BC8A302F16BCA03A3717BC97343318BC8F31301ABC8D2E2E1BBC7E27281DBC8328291EBC8027281FBC82272921BCB6403D
22BCC6474324BCB5433E25BCD9504B26BCA2373628BCA2343429BCAD3C3A2BBCA034342CBCCA48442DBCC947442FBCE2554E30BCD74E4932BCD04B47
33BCD34C4835BCBA413E36BCC94B4638BCC4454239BCCC4B463BBCB6423E3CBCCB48453DBCA334353EBCB63C3B40BCB53D3C41BCA8383743BC982E30
44BC7D242646BC7A202447BCA4303248BCBD413F4ABCFF685F4BBCFF655C4DBCC448434EBCCE4A4650BCDF544E51BCD24F4953BCEE5A5354BCCD4B46
56BCD34F4957BCD64E4958BCD84F4A59BCBF45415BBCCE49465DBCBE423F5EBCCD494560BCC6454261BCE6534E63BCEB595264BCF25B5465BCFC5F57
67BCB43E3C68BC8B282A69BC8123266BBC8021256CBC701D216EBC7F21256FBC751E2271BC751E2272BC79202374BCB63D3C75BCA9353676BCAC3737
78BCD64E4979BCD9524C7ABCF95E577CBCF7685B7DBCED5B537FBCEA5C5480BCF1635882BCFF856F83BCFF7B6885BCFF756586BCFF867288BCE8735F
89BCF86F5F8ABCC044418CBCE861568DBCE565578FBCF2705F90BCD3504A92BCB1403C92BCB1403C94BCC34D4596BCB7464097BCB4433E99BCD9554D
9ABCD7584E9BBCC147429DBCD14D489EBCDC544DA0BCE55951A1BCE25A51A3BCE8695AA3BCE8695AA5BCEC6F5EA7BCD75A50A8BCE15E53AABCE96E5D
ABBCF07C65ACBCDF7B62AEBCE78266AFBCC66B56B0BCBB5E4DB2BCC76151B4BCD46756B5BCD86756B6BCC2554AB8BCCD5D50B9BCD55D51BBBCC96653
BCBCCA6653BDBCD56354BFBCBB4842C0BCD1554CC1BCC54C45C3BCCF544BC4BCBC5649C6BCC05C4DC7BC9C483DC9BCAE443ECBBCC4544ACCBCB4453F
CDBC913431CFBC7F2929D0BC7B2828D1BC6D2323D3BC5C1B1CD4BC6F2022D5BC5D1C1DD7BC5E1B1DD8BC722224DABC8F3431DBBC7F2F2CDDBCAF4A41
DEBC9B433AE0BCB65749E1BCAA5244E2BCA54B40E4BC9B443BE5BCA95144E7BC913833E8BC7C2F2CE9BC80312DEBBC95453BEDBC6A2A26EEBC732F2A
EFBC753C31F1BC5C3529F2BC573328F4BC553227F5BC522E24F7BC512A22F8BC48231DF9BC532520FBBC5A2923FCBC592823FEBC4F251FFFBC49221D
00BEC0574B02BECF5E5103BDBF564B04BDCE5E5106BEDE725E07BEE4766108BEDF715D0ABEE67E650CBDE57E650CBDE57E650FBDE97C6410BDBD564A
11BDAF494113BEB3484114BD8E333115BE9C3A3617BD92323119BD8B2E2E1ABD872B2C1BBD842A2B1CBD802A2A1EBD8B2D2D20BE9C333320BD8D2D2E
22BEC8494524BDC64B4525BEC4484326BEB13E3C27BDA237352ABE8B2C2D2BBD922C2E2DBDB23E3C2EBEC246422FBED44B4830BEC6464332BDDD534D
33BDEA615635BDF2605736BDD3504A37BEDC595039BD9932313ABECB48453CBDF25A543DBEDF544E3EBEEA555040BED3494742BDA7383743BD973131
45BE952E2F46BD6F1E2148BEDC4F4B48BEDC4F4B4ABED24F494BBDFA63594DBDDD544D4FBDEC5A534FBED14E4851BDE6575053BDF95F5754BDD3504A
56BEDA564E57BEEF5A5359BEE756505ABDBA433F5BBECB49455DBDBB423F5EBE9730305FBE982F3061BEAC383862BDDF514C64BDF55D5566BEE95B53
67BDCF4D4768BEA0323369BD992E306ABEA231326CBD781F236EBE781F236FBD761F2270BE771F2372BE721D2173BE7B202475BE81222676BE9C2F31
77BDCC464479BDD44E497ABDEA58517CBDFE695D7EBEF0685B7FBEFF716281BDE5675882BDE9625683BDF5635984BDFF6A5E86BEE3595187BDFF7363
89BEFF85728ABEFF71628CBDD9574E8DBDD964558FBDD95B5090BDDB584F91BEEF5D5593BDE15F5494BDD25C5096BDB9454097BECF504998BED6574D
9ABDC94B469BBEB2413D9DBDD9504B9EBDFF6C5FA0BDD9584FA1BDD3554CA2BEDC6A58A4BEE1745EA5BDC95D4FA6BDD86354A8BDC75F50A9BDE16959
ABBEEE8469ACBDCE745BAEBEE17A61B0BED96C59B1BDCC6654B2BED16554B3BED46C58B5BDC95F50B6BDCB6252B8BDE46A5AB9BECF5A4EBBBDC76050
BCBECB6252BDBEDF6456BFBEB5453FC1BDCA4D47C2BEBD5147C3BEC05449C4BDD56052C6BDC86854C8BDA5443CC9BDA2423BCBBDCD5049CCBDAE453E
CDBE772927CFBE943633D0BD7B2828D1BE641F20D3BD511719D4BE682021D6BD752525D7BD662021D9BD8A302EDABD983734DBBDA63E3ADDBD953D37
DFBDB44F44E0BE953C36E1BD974139E2BD95453BE4BDA24C40E5BE8E3F36E6BD99423AE8BE6B2524EABE97433AEBBD8E3E36EDBD672624EEBD75352D
EFBE713F32F1BE653A2DF2BE60362BF4BE5D352AF5BD513025F6BE553227F8BE543126F9BD502922FBBE502922FCBE48231DFEBD592822FFBD542721
00BFCF5E5101BFDA655603BFD96B5904BFDE725D06BFDE715D07BFE5746008BFE67D640ABFEA80660BBFE579630DBFEA7A630EBFE1745F10BFE1705D
12BFAF484113BFC5514814BFB4474115BFBE4C4517BFC34E4718BF9234321ABF9933331BBFAE403C1CBFE85D541EBFC24A441FBF9F363521BFA23635
22BF9E353423BFBB423F25BFBE424027BFA2373527BFA2373529BFA035352BBFA93C392CBFB7403E2EBFD5504A2FBFB63F3D31BFEC575132BFFF665E
34BFFA6D5F35BFFC6A5D36BFFF6A5F37BFFF6B5E39BFDB544D3BBFFC61593CBFEF5C543DBEDF544E3FBFFA6C5E40BFEA595242BFC1414043BFBF4340
44BF8F2E2E46BFB7393A47BE82262849BFCF4B474ABFF15C554CBFF45E564DBECA4B464FBFDD554E50BFE1544E51BFDD524C53BFD9524C54BFE15D53
56BFEC625757BFE9655858BEE0544E5ABFD9504A5BBFC545425CBFA231335EBFBC3C3C5FBFA6363660BF942F2F63BFB43D3C64BFCC494565BFFF625B
67BFC8484468BF8D292B6ABF8126286BBF8024276DBF7E21256EBF7D21256FBF80232670BF741E2272BF7C202473BF771F2375BF7E212576BF812326
78BFDE524C79BFCB4B467BBFF15B547CBFFF70617EBFE85D547FBFF86A5D81BFD0544B82BFD6514B83BFE7595185BFDB544D86BFC54A4487BFC84B45
89BFFF72668ABFFF75688CBFDD554E8DBFE35B528FBFE15B5290BFEA6F5D91BFF06D5D93BFBA423F94BFD64F4A95BFDE554E97BFCF4E4898BFC34B45
9ABFB845409BBFB4423E9DBFD7574E9EBEFD6E609FBFE8705DA1BFF08067A3BFCE6C58A4BFCA6A56A5BFDD705CA7BFE8725EA8BFDE765FA9BFD9745D
ABBFFF8E71ACBEE07C62AEBFDB7C62AFBFD46E59B1BFD8765EB2BFCE6A57B3BFE47E64B5BED86756B7BFB65447B8BFE96C5BBABFCF5A4EBBBFC85C4E
BCBFCE5B4FBDBFD1514ABFBFB2433EC0BFB0443EC2BEBD5147C3BFC9554BC5BFD05A4EC6BFD76A58C8BFAE4E43C9BF914037CABFAC433DCCBFCE5B4E
CDBF9A3935CFBF983834D0BFAC3E3AD2BF7E2929D3BF682021D4BF6D2122D6BF671F20D7BF611E1FD9BF993935DABFA03D38DCBFAB413CDDBFA7413B
DFBFB64E44E0BFA2423BE1BFB65347E3BFA04A3FE4BF9E483DE6BF893531E7BF672423E8BF622422EABF8B4137EBBF83332EEDBF7C3B32EEBF5C2F27
F0BF6C3A2FF1BF6D3C30F2BF673A2EF4BF61372BF5BF64392DF6BF5E362AF8BF543127F9BF523126FBBF512C23FCBF4F2A22FEBF48231DFFBF532520
00C0DA675701C0D96A5903C1E6736004C1E67B6305C0E6746007C1E77A6309C1EB7C650AC1E777620BC0EB7B640DC0E1735E0EC1E974600FC0E7725F
11C0E06F5C12C0B34E4414C0C8534A16C0BD4C4516C0BD4C4518C1DB59501AC09334321BC0BB46411CC0CB524A1EC1E15A511FC0BD474221C0AB3C39
22C1B5413E24C0B13D3B25C1D44E4926C0DE534D28C0D44E4929C0B13C3B2AC1BE44412CC0C047422EC0E658512FC0C0464231C0D7504A32C0FA6058
34C0FF7A6734C1FF6E6236C0F2655938C0FC675C39C1FF6A5E3AC1D4534B3BC1E158503DC1FC60583EC0FF706440C1F4685B42C1B93F3D43C0CE4A46
44C1A5343446C08E2D2D47C09B303149C0B23A3A4AC0E5554F4CC0D24E484DC0DE544D4FC1DE534D50C0D14D4852C0EA5F5552C0EA5F5554C0FF6F61
55C0F66C5D57C1FF6F6259C0ED625759C0ED62575BC1D64E495DC1D94C495EC09931315FC0982F3061C0BD3E3D62C0A7383764C0A6363665C1B8403E
67C0F3595368C0B23C3B6AC0892C2C6BC1B1403C6CC1B7423E6DC08023266FC07D212571C07A202472C07A202474C0761F2375C1952E2F77C1862729
78C0F1575279C0D74E4A7BC1D44E497CC0E758517EC0E859517EC0E8595180C0D5524B82C1D5524B83C0F7605785C0E85C5386C1D5514B88C1D7574E
88C0EA63578AC0FF6D628CC0D1554C8DC0F86F5F8FC1D2645490C0F6786492C1B23F3C93C0A7373695C0C0464295C0C0464297C1FC706098C1DB5B51
9AC0E0554E9BC1DE5D529DC1E168589EC0E26F5C9FC1D06353A1C0F9836AA2C1F9866BA4C0BA5D4CA5C0EB7661A7C1E57560A8C1DF715CAAC1DE715C
ABC0EF886BACC1EB7761AEC1CA6955AFC0E47861B1C0CC6D58B2C0BD6451B3C0DA775FB5C0E76C5BB6C0CE6252B8C0D36454BAC1CD594EBAC0DC5D52
BCC1B64841BEC0D14F49BFC0CB4C46C0C0BD4C44C2C0BF5047C3C0C24F46C5C0CD544BC6C0E96C5CC7C0DB6D5AC9C0A9473ECAC0BE4E45CCC1B0443E
CDC0A33D39CFC0A9403BD0C0BE4A43D1C1BA4F46D3C06C2222D5C0782626D5C0782626D7C06F2625D8C08C3431DAC0B3453FDBC1AD453EDDC0A13E39
DFC0AE443EE0C09E423AE1C0A34B40E2C0AB4E42E4C1953935E6C06A2624E7C16E2725E8C0652623EAC16C2826EBC1863530ECC07B362FEEC05E3027
F0C066352BF1C15E3027F2C069392EF4C0683C2FF5C061382CF7C062372CF8C163382CF9C162372CFBC1573228FCC0543026FEC0502A22FFC0502921
00C1DD715D01C2E4725F03C2E67E6504C1E67B6306C1EC826807C2EC7D6508C2E777610AC2DE715D0CC2E56E5D0DC2E06A5A0FC1E26E5C10C2E37C63
11C2E77E6512C2EA786214C1CE584D16C1DB5D5217C2EF705F19C2C04C451AC2B947421BC2C94D471CC2DE574F1EC1E15A511FC2DE585020C1DB534D
22C2D4514B23C1CF4E4825C2CD4D4727C2C3484328C2AD3B3929C2A838372BC1C649442CC1E2544E2EC1DD534D2FC2E7595230C2F8645932C1E85951
33C2E75B5234C1FF6E6236C2EA5E5438C2FE6E6039C2F2665A3AC2E05B513CC2D5504A3EC1FF635B3FC2FB655B40C1F4685B42C2CA4C4643C1C0413F
45C2902C2D45C2902C2D47C27F252749C2A938374AC2AE37374CC2B63D3C4DC2B13B3A4FC2B43C3B50C2B83E3C52C2CD4A4652C2CD4A4654C2FB655B
55C2DE534D57C1FF6F6258C2E5625659C2F86F5F5BC2EB58525CC1C648445EC2BE3D3D5FC19A2F3061C2A83A3862C2CD494564C2AF3E3B65C2BE423F
67C2D54B4868C1C242406AC2B7433F6BC2B73F3D6DC2C445426DC2C445426FC2A0323371C2992E3072C2A0343473C2A3363575C2BF3F3E76C2BA3F3E
78C2CD49457AC2EC57517AC2EC57517CC2FF685D7DC2F2685B7FC2E25F5480C1CC4C4682C2DC544D83C2E35D5385C2CA4F4886C2CF4F4887C2E05C52
89C2F260578BC2EF715F8BC2EF715F8DC2FF76668FC2E2665790C2DD5E5392C295323193C2A3373694C2BB423F96C2D6594F97C2D8594F98C2DC5C51
9AC2ED61569BC2E8685A9CC1F16F5E9EC1E76D5CA0C1EA7661A1C2E67660A2C2F57F67A3C2E57D64A6C1E7705DA7C2E2715DA8C2CA6754A9C2F37B65
ABC1F07B65ADC1DA705BADC2DA705BB0C2E07C62B1C2C16552B2C2D5765DB3C1BD604FB5C2C06552B6C2AD5848B8C2C56050B9C2B9584ABAC2D65E51
BCC2B34640BDC2A93F3BBFC2CC4C46C0C2CC524AC2C2BC4742C3C1AD413CC5C2B34D43C6C2BD574AC7C2C3594CC9C2B14841CAC29A3B36CCC1B0443E
CDC1B5443FCEC2BF5047D0C2BA4E45D1C2C05449D3C2AC443DD4C2AD443ED5C2A13C38D7C186302DD8C2983A36DAC2A7413BDCC2B3453FDCC2B3453F
DEC28C3631E0C2993F38E1C2BA5749E2C2C2594CE4C27C2B2AE5C1822E2CE7C2712726E8C1883531EAC2762D2AEBC2742E2AECC27F4437EEC1613229
EFC164342AF1C2613229F2C2633229F3C2613129F5C26F3C30F6C26D3D31F8C2663A2EF9C25D352AFBC261372CFCC25E362AFEC1533026FFC2553328
00C3E4786102C3E8816703C3E87C6405C3EB7C6506C4E0725E07C3E0735F09C3E1705D0AC3E66F5E0BC3E6725F0DC3E678620FC4E973600FC3E07B62
11C3E46E5C13C3E0695914C4CC5C5016C4A9453E17C3DA5D5218C3F17E661AC4E6715E1BC3A93E3A1CC3C24A441EC3F4655A1FC3DA574E21C3DF5750
22C3D5534C23C3F05C5525C3D54F4A26C3D24F4928C3BA413F29C3BA413E2BC3D44E492DC3D04E482EC3D8504B2FC3E6575131C3FF655C32C3F65E56
33C3F15C5534C3EA595236C3EF655937C3FF756639C3F365593BC3C748443CC39833323DC3AF403C3FC3FA5C5640C3DE524D42C3C3444143C39A3131
44C4902C2D45C3B2393947C384272949C3AA37374AC3B83F3D4CC39C30314DC3A133334EC3B53F3C50C4BD434051C3C3464253C4C1474254C3C94844
56C3E6575057C3FD695D59C3D65C505AC3C550475CC3D14F495DC3EA59525EC3D04A465FC39D313261C3C9494563C3CC4A4664C3C0454165C3DE524D
66C4E5554F68C3D44C486AC3B83F3D6AC3B83F3D6CC3B03D3B6EC3B33D3B6FC3DC504B70C3B8403E72C3AA393874C3A4363675C3BF403F76C3C54643
78C3CA49457AC3FA5E577AC4ED5A537CC4F46E5E7DC3FF71627FC4FF6A5E80C3E6635782C3D7564D83C3DD5C5184C4CA574C86C3F7706087C3DF5B51
88C4DE5B518AC3E263568CC3E169598DC4E064568FC3F3615790C3F45F5691C4CB574C93C3BA474194C3E0544E95C3E0615597C3CF534B98C3E25D53
9AC3DF61549CC3F46F5F9DC3E05F549EC3F26C5DA0C3E56D5BA1C3C75F4FA2C3E06A59A4C3E67962A5C3DE715CA6C3DB735DA9C3E3725EAAC3DB6857
ABC3FF856FACC3E57560AEC3DB765EAFC3C86D57B1C4DB8566B2C3BF6B54B4C3CD715AB5C3BE6853B6C3C86754B7C4C16150BAC3CD5E50BBC3E66256
BCC3D45A4FBEC3A9403BBFC3CB5049C0C3BF4E45C2C3BC4943C4C3B14941C5C3BA5046C6C4B75146C7C3B65146C9C3B64841CBC3AE463FCCC3B2443F
CDC4C35349CEC3BB584AD0C3C15549D2C3B94E44D3C3A74C41D4C3B54C43D5C39F3E38D7C389312FD9C39A3C36DAC39F3E38DBC3933833DDC4A4413B
DEC3943D36E0C3B04941E1C3A1433BE3C37E302CE4C3581E1DE5C37E2F2CE7C37F302DE8C37D312DEAC37A302CEBC3783830EDC36C4032EEC361372B
EFC3522C23F1C35A2E26F2C366362CF3C35C2F27F5C364332AF6C366362BF8C469382DF9C365392DFAC364392DFCC3673A2EFDC35F362AFFC3563227
00C5E5796202C5EB7B6403C4E97C6405C4E2745F06C5E5725F07C5E8735F08C4E7725F0AC4E3705D0BC5E37C640DC5EA78630EC4E87F660FC5EA6E5D
11C4E86C5C12C5E7715F14C5E0675815C5C1544A17C4D55A5018C4F277631AC5EF886B1BC5EE7F661CC4D1534B1EC4DF58501FC4ED675A21C4EC6157
22C4DE574F24C5DA544D25C5AF3E3B27C5CE4D4828C4B5403D29C5B4413D2BC5D04E482CC5CC4C472EC4E357502FC5CC4C4630C5CC4B4632C4E4544E
34C4FF6A5F35C5EF5C5436C5FF645B37C5F9605839C5FE655B3AC5E3564F3CC5EE59523DC4AA3A383FC5A7353540C591292C41C580232643C58B272A
44C592292C46C5A0343447C59D333348C5C647434AC4B13B3A4BC4962F304DC48B292B4FC5C945434FC5C9454351C5D44F4A52C5E5575054C5D7514B
56C5F05B5457C4E15A5158C5E859515AC5E657505BC5E5544E5DC5BF46415EC4E456505FC5F95F5761C4B9443F62C59B373464C5E9595266C4E5554F
67C4E6514E68C5F261576AC5C346426BC4B6433F6CC5922F2F6EC5C146426FC4D44C4870C5BD434072C4BD444073C5B8403D74C5A1363576C5D74F4A
78C5C2484379C5E058507AC5F660577CC5F771607DC5F1675A7FC5FB615980C5FF6D6182C4D3544C83C4D5605285C5DC6C5986C4C65E4F87C5CD6554
89C5DF64568AC4E761558CC4C6584C8DC5C95B4E8EC4CD564C90C5F5605791C4CB574C93C5CF594E94C4DB5D5196C5DF635597C4BB494399C4F66D5E
9AC5CF5E509CC5D5594F9DC5D55A4F9EC4FF7263A0C5F57260A1C5BF4E46A2C4E05C52A4C5D1514AA5C5DC554EA7C5D75D51A8C5F16F5EAAC4EB7360
ABC4FB7E67ACC4F98169ADC5FF8D71AFC4F38C6DB1C4DB8566B2C5D0735BB4C4DE745EB5C5D56454B6C5DA6B59B8C5BE574AB9C5AB4E42BBC4DF5C51
BCC4D75C50BEC4D2554CBFC4C75048C1C4AD4A41C2C4BD5348C3C4B15446C5C5B55548C6C5C26250C7C5BD5C4DC9C5BC5147CAC4A2433BCBC4CA534A
CDC4C35349CFC49F443BD0C595463BD2C4CF594ED3C5AD4940D4C5B35045D6C5B94741D7C583302DD8C588302EDAC489322FDBC4692322DCC4B0423E
DEC4954038E0C58F3933E1C580332EE3C4591F1EE4C5772F2BE5C57F312DE7C4863630E8C578302BEAC57A3930EBC4764134EDC5743F32EEC5703D31
EFC5794637F0C5764636F2C5593027F4C464352BF5C45E3027F6C45E3027F8C469382DF9C46A392EFAC56D3B2FFCC568392EFDC5683C2FFFC45D352A
00C6EB7C6501C6E7776202C6E3756005C6E56E5D05C6E56E5D07C6E6746009C6E27A630AC6E07B620BC6E87B640DC6EA6D5D0EC6E56C5C10C6E36E5C
11C6E76E5D13C6D7615414C6D9635516C6BB4F4617C6D55C5118C6E974601AC6EE81681BC6F88A6D1DC6EB695A1EC6E65D5320C6DB584F21C6FA6E5F
22C6DE5C5224C6EE605625C6CB4C4627C692303028C6B8403E2AC6E0544E2BC6C84B462CC6CF4C472DC6E3554F2FC6DF554E31C6D6504A32C6F25B54
33C6DB534C35C6E2554F36C6E5575038C6F15E5639C6F05F563AC6C44B453CC6AC39383DC6A033333EC6A4343540C688252942C683232743C6962A2D
44C69C2E3045C69D313247C6A4333448C6BA423F4AC6A535354CC68627294DC6AA37374EC6B3413D50C6EB595251C6E3554F52C6E6575054C6E65650
55C6DF544E57C6D5504A58C6E5554F59C6F363585BC6CA4B465CC6FF655B5EC6D9504A5FC6D9574E61C6E15E5362C68B2C2C64C6BD423F65C6EC5952
67C6D64C4868C6BC403E69C68E2D2E6BC68A2A2B6CC6922C2E6EC6922B2D6FC6B7403D70C6BB413F72C6B5403D73C6AF3E3B75C6B9403E76C6FF615A
78C6E05E5379C6DF63557BC6FF71637CC6F7645A7DC6F063587FC6EC5B5380C6EB5B5381C6FF6D6183C6FF897185C6EF776286C6FD7D6787C6EB7460
89C6CB594D8BC6FF6B5F8CC6F36F5E8DC6D4554C8FC6C1534890C6CA524991C6D65D5192C6E2635694C6D15C5095C6DD5F5397C6EA615699C6DF6958
9AC6D1594E9BC6CB574C9DC6DA574F9EC6D85A4FA0C6C9534AA1C6D04F49A2C6D44F4AA4C6D4514BA5C6C84B45A7C6CF534BA8C6CA584DA9C6D26353
ABC6D36B58ADC6DA715CAEC6FD816AAFC6E1715DB1C6DE6E5BB2C6E9735FB4C6C46351B5C6CE6453B6C6BD604EB8C6E1725DB9C6B05547BBC6BE4F46
BCC6B1423EBDC6D1514ABFC6C95048C0C6D75F52C1C6D16353C3C6D05D50C5C6CA5F50C6C6C06250C8C6B95146C9C6C05A4CCAC6AB4D42CCC6A2433C
CDC6C3564ACFC6B75A4BD0C6A95144D1C6BF5649D3C6BF5248D4C6A9443DD6C6A5423BD7C688312ED9C6752827DAC68E3431DCC6A73F3ADDC6B0443E
DEC69A3C37E0C6903B34E1C6883330E3C68E3733E4C684332FE6C681342FE6C681342FE8C6732F2AEAC6864D3CEBC6744536EDC67B4134EEC6744133
F0C6744033F1C67E4B3AF2C66A3E31F4C6522C23F5C65B2F27F7C666362CF8C65E3027F9C6623129FAC6613229FCC66F3C30FDC66C3C30FFC6693C2F
00C7E1735F01C7DF715D03C8E26F5D04C7E7746006C7E6756007C8E77E6508C8EA7A630AC7EA75610BC8E26A5A0DC8E56F5D0EC7E36B5B10C8D56053
11C7E1675813C7D3615314C7D5615415C7CD5D5016C7B8504718C7EC715F1AC8E66E5D1BC8EF80671DC7EC6D5D1EC7F271601FC8F66D5E21C8DD5D52
22C7F4655A24C8F0675A25C7DF5C5226C7A0373528C8AD3B3A2AC78F2F2E2BC88C2C2D2CC8992F302DC87623252FC7CB4B4630C8C9494532C8E1554E
33C8D8524C35C8D44F4A36C7EB595237C7D9514B39C7E556503AC8D24B473CC7A032333DC79F33333EC8C0413F41C87A212441C778202443C7772023
44C788262946C89B2D2F48C7962E2F49C8982E304AC8AD37384CC79830304DC8A837364EC7B53D3C50C89C313251C8AF3C3A53C8F45C5554C7DD544D
56C8F5605757C8F75F5758C7D14F4959C8D4524B5BC7E067575DC7C54E465EC7BC43405FC7D2544B61C7D8544D62C799313163C7B83F3D65C8B03A39
66C8B73D3C68C8A134346AC88B282B6BC87F23266DC88C25296EC784252870C7D84F4A70C7D84F4A72C7C2464273C8DF524C75C7A83C3976C7DE514C
78C7FF766579C8DC63557BC8E868597CC7E962577EC8DB62547FC8F3625880C8E75E5482C7FF6A5E83C8E3645684C8FA756386C7F2726087C7F57462
89C7D960538AC8DE60548CC8F6665B8DC7E764578EC8F575628FC7DA655691C7D2695693C8D95E5294C8EB665896C7D0594E97C8DA645598C8DB6053
9AC7CA5F509BC8DC63559DC8E85B539EC7DA5E529FC8CC4E48A1C8B5433EA3C8C64A44A4C8DA514BA5C7D9514BA6C7C94C46A8C8C44A44A9C8E2544E
ABC8DA574FADC8D6584EAEC8C2554AAFC8CB5149B1C7E36859B2C7D46555B3C7EA7460B5C8EF715FB6C7CB6654B8C7DA6757B9C8C76150BAC7B65749
BCC7C94F48BEC8CC594DBFC8B35346C0C8DC6857C2C8C66251C3C7C8594DC4C7C75A4DC6C8C46954C8C7B45246C9C7B55447CAC7B14740CBC88E3933
CDC8A03D38CFC7CE6051D0C7C8554BD2C8933834D3C7C75148D4C7C35148D5C7AB4C42D7C8A3413BD9C7742A28DAC7662222DBC86A2423DCC7953633
DEC8A9433CE0C7923833E1C7672322E2C7722827E4C7782C2AE5C7772E2AE7C779302BE8C8793B31EAC7764436EBC7824B3BECC87A4838EEC7733F32
EFC8724234F1C7703C30F3C8723E32F3C77E4B3AF5C75F352AF6C864392DF8C8552D24F9C765352BFAC865352BFCC8603128FEC76E3B30FFC76E3E31
00C9E7715E01C9E06A5A03C9E5786204C9E27B6305C9E07B6207C9E7705E08C9E66A5B0AC9E66C5C0BC9E26C5B0DC9E66B5B0EC9E2675910C9D36153
11C8DA635513C9BE554A14C9C4584C15C9B24E4516C9AA4B4218C9B84E4519C9CB564C1BC8EF80671DC8E26D5B1EC9EC705E1FC9E45D5321C9F56B5D
22C9ED605624C9D6574E25C9F1625827C9F2605728C9C0484329C9BA44402BC9A034342CC9952E2F2DC98326282FC989282B31C9AD3C3A32C9CF4C47
33C9D34E4935C9CA4A4536C8D5504A38C9DA504B39C9C0413F3BC8B53D3B3CC9A734353DC99430303EC8C0413F40C99B323241C9731F2243C9711E22
44C97A202446C98D292B47C88F282B48C98D262A4AC99B2F304CC9A235344DC9C03F3F4EC9B43C3B50C9AB393851C99C323253C9B63C3C54C9D7514B
55C9E1554E57C9F0625858C9FF6F6159C9FF74645BC9FF7B675DC9E56E5C5EC9F06A5C60C9CA534A61C9CB494563C9B43E3C64C9A0343465C9BF4240
66C9B03A3968C9A033336AC88B282B6BC97720236DC96C1C206EC97520236FC988262971C9CC494572C9D24D4874C9DA504B75C9F65D5676C9EF5A53
78C9FB6F6079C9EA6D5C7AC9F0705F7CC9E361557DC9EC65587EC9E0574F80C9E4615581C9CD5A4E83C8E3645685C8E9695A86C9F06F5E88C9F47562
89C9EE6C5D8AC9E45A518CC9F65D558DC9F363598FC9C55C4E90C9CF645392C9C95A4D93C9E25B5194C9BF4F4695C9E3635697C9E2625599C9DB6355
9AC9EB6B5B9BC9F260579DC8E85B539EC9D15049A0C9C44844A1C9BB4641A2C9B4423EA3C9AB3D3AA5C9C64844A6C9C94B45A8C9BF4742A9C9C34843
ABC9D9514BACC9EB5D54AEC9D4584EAFC9DA5F52B0C9DD6154B2C9E56B5AB4C9E57761B5C9D66857B6C8D66555B7C9CE584DB9C9C5584CBAC9DE6657
BCC9B94F45BEC9D76656BFC9C76653C1C9B55F4DC2C8C66251C3C9C1574BC4C8D86A58C6C8C46954C7C9BE5E4EC8C9B65749CAC9B55346CCC99A3B36
CDC9983B36CFC9AC443DD0C99C3E38D2C9A9433DD3C8BA4C44D4C9BC5348D6C9B0453FD7C8A3413BD9C9742626DAC9591C1DDBC9642021DDC9AB403B
DEC8A9433CDFC96F2625E1C96C2424E2C9652322E4C9622523E6C87E332EE6C9823630E9C983493AEAC9834C3CEBC97D4B3AECC97E4A3AEEC9824B3B
EFC97B4838F1C9713F32F2C9793F33F4C96F3A2FF5C8704233F6C97F4C3BF7C9673D2FF9C9522C23FAC95B2F27FCC8603128FEC9623229FFC95F3128
00CAE4725F01CAE6766103CAE17D6404CAE87F6606CADF695907CAEA6D5D09CAE56D5C0ACAE6715E0BCBE267580DCBD361530FCBCE5E5110CAD15F52
11CABF564B12CAB4514714CAA94B4115CAA74A4117CA9D453D19CADF655719CADF65571BCAE362561DCAF282691ECAEF7F671FCBF4816821CAF06B5C
23CAE45A5223CAE45A5225CAD0514A26CAE45A5228CAC74B462ACABD44412ACABD44412CCA85292A2DCA8F2B2D2FCA8F2B2D31CAAE3D3B32CA973030
33CA9D333335CAB23B3A36CBD04C4738CAC1454239CA992E303ACB8226283CCA992E303DCAB13A393FCACA4C4640CA97303042CA7E222543CA7D2225
44CA86242846CA942B2E47CA7B222549CBA132334ACA942B2E4CCAC644424DCAD64C484ECAD04C474FCA922D2E51CACD494653CAC1434054CAA63636
56CAFF675E57CAF5685B58CAF9726159CAFF826C5BCAF272605CCAFF74635ECBFC756360CBDD584F61CBE4564F62CAA4373664CAA83A3865CAC04340
67CAD44B4768CBBD413F6ACAA032336BCA89292B6DCB8C2B2C6DCB8C2B2C6FCA78222471CAD24C4772CAD44E4974CAD9504B75CAE9575177CAF96359
77CAF9635979CAE464567BCBE376607CCADF5C527DCAD95B507FCAE9745F80CBDF675881CAFF7E6983CBD5544C84CBDB564E86CBF26D5D87CAD96455
88CAEC73608ACAD6524B8BCAE858518DCAE35B528ECAF6766390CAE77C6491CBD3695693CBC75C4E94CAB0453F96CAD55F5297CADA645599CBD46052
9ACBB44D439BCBA7403B9DCAEF5A539ECBF563589FCBF56459A1CAB94640A2CAA53C39A4CAC74A45A6CABA4440A7CACC4A46A8CAF45B54A9CAC84C46
ABCAD8504AACCBC14943ADCAE45750AFCBE15850B1CBCC534AB2CAC5554AB3CADD6B59B5CAEB705EB7CBD96857B8CAC9554BB9CBD35F51BBCADC715C
BCCAB14E43BDCACC554BBFCACB554BC0CBB0433EC2CAC65048C3CAAA3D3AC4CABB4842C6CABA4E45C8CBBF6C55C9CAC35349CACBB34F44CBCAC0584B
CDCAA1443CCFCAB74741D0CBAE433DD1CAA8423CD3CBA9463ED5CAAB433DD6CB621F20D7CA7A2728D9CA6A2122DACA6D2524DBCA5D1C1DDDCA8E3431
DECA702625DFCA6A2323E1CA5A1E1EE3CA702A27E4CA7F322EE5CA8D3A34E7CA814638E8CB844A3BE9CA753F33EBCA7C4738EDCB844D3CEECA7E4A3A
EFCB7E4B3AF1CA744536F2CA724334F4CA754034F5CB7A3F34F6CA703D31F8CA794838F9CB7D4B3AFACA5E3429FDCB552D24FECA66362CFFCA5C2F27
00CCE07B6201CCE97D6503CCE0685904CCEA6D5D06CCE36B5B07CBE66E5D08CCE76E5D0ACBE4695A0BCCD963550DCCD15F520ECCBF564B10CCB25046
11CCA94B4112CCA74A4114CCA0463E15CBA0463E17CC9E453D19CBAA49411ACCAB49411BCCD55B501DCCE264571ECCF5886C1FCCF5886C20CCE57B63
22CCFA726223CCEC615625CCF25F5626CCCA4E4728CBD1504A29CCD8534C2BCCBD45412CCCD7524C2DCCC448442FCC912C2E30CC892A2B32CBA63736
33CB912D2E35CC962F3036CCC2434137CC9E343339CB982E303ACB8226283CCCA032333ECCBC413E3FCBDF544E40CB9F323341CC85272943CC8F2C2D
44CB75202346CC7D252747CB86262949CC932C2E4ACC9E32334CCCA031324DCBBB403E4ECCB1393950CCCC4A4651CCCC4B4652CCE5554F54CCC04340
56CCEA585257CCF5685B59CCF771605ACBFF856D5BCCFF836D5CCCFF866E5ECBFC75635FCCFF816B61CBE4564F62CBD64C4864CCEB605565CCCC4D47
67CBB13D3B68CCAB38376ACC8D2C2D6BCC922C2D6CCB9932316DCCA034346FCC87292A70CB962D2F72CCCC4A4573CCE2554E75CCFC605877CBEA5C53
78CCDE715C7ACCEF715F7BCCE06C5A7CCCE16F5C7DCCE064567FCCF6716080CBDF675881CCF1675A83CCDE554E85CCE3575086CCFF695E87CCFF7765
89CBED65588ACCDF60548BCBDD534D8DCCFF7E6A8FCCF9786490CCF27F6792CCFF856D93CCD2645495CBB9484296CCDC5B5097CCE3625599CCD56A58
9ACBB44D439BCCCD544B9DCCA63E399ECCCD5049A0CCEE5A53A1CCBA4741A3CBBE4641A4CCA73D39A5CCB8443FA7CBB03F3CA8CBD8514BAACCB1423D
ABCCA43D39ACCBC14943AECCCC4B46AFCCC94C46B0CBED6458B2CCC35349B3CBD05E51B5CCE46959B7CCE66D5CB8CCD56153B9CCC2594CBACCFB7A66
BCCBBD4D45BDCCB84640BFCCD6514BC0CCAE423DC2CCBB4641C3CCD2554CC5CCCB6453C6CCC76F58C7CCC36B55C9CCD5725BCACCB75D4CCCCCBD5448
CDCCA3493FCECC9D3B37D0CCB0443ED1CBA0433BD3CCA5473ED4CBA5423BD6CC652020D7CC591B1CD8CB621D1EDACC672222DCCC5E1D1EDDCB86312E
DECB6B2524DFCB6A2423E1CC752C29E2CC883430E4CC873832E5CC9A4A3EE7CB734033E8CC743F33EACC81493AEBCC794235ECCB804839EECC7E4839
EFCC834F3DF1CC7E4A3AF2CC7A4838F3CC8A513FF5CB7A3F34F6CC774033F8CC753F33F9CB7D4B3AFBCC804C3BFCCC653B2EFECC522C23FFCC5B2F27
00CDEA776201CDE16B5A03CDE36B5B04CDE66E5D06CDE76E5D07CDE2685909CDD561540ACDD361530BCDD561540DCDBD54490ECDC6594D10CDAC4C43
11CEA2463E12CDA0463E14CD9B443C15CEA1463E16CD9F453D18CD9E453D1ACD9E453D1BCDCA584D1CCDCE574D1ECDEB73601FCDF3876B21CDF08369
22CDF07A6423CDF5756225CDE2595127CDE35A5128CDE0575029CEE85D542ACDD2504A2CCDC949452ECDF05C542FCDC4494431CD8B2A2C32CD962D2F
34CE99303135CD942F2F36CD962F3037CEA8353639CD87292A3BCD8C2A2C3CCDA235343ECDA836363ECDA8363640CD9A2F3141CDA4333443CE9E3031
44CDA1343446CD7D232648CD76222449CD9F31324ACDAA36374BCE9B31314DCDA02F314ECD8F2D2D50CDB03D3B52CDF15A5453CDDC534C54CDB8423F
55CDA8393857CDF35E5659CDFF716259CDFF71625BCDFF74635CCEE86A5B5ECDFF88705FCDEE786361CDCF605163CDFF6E6164CDF1645965CDDC554E
66CECD4A4668CDAB38386ACD8127286BCD8A292B6CCD8E2B2D6ECD8F2A2C6FCDA0323370CD9E343372CDC0434074CED2514A75CDE55A5276CDF46258
78CDEF705F79CDE268587ACDF77D667CCDF17A647DCDE169597FCDE65F5480CDE25E5382CDED5E5583CDE65F5484CDDF585086CDF0645887CDEE5E55
88CDDB59508ACDF15E558BCDEC63588DCEFF6E618ECDFF7A6690CDFA796591CDEF725F93CDD3605294CDCD4F4895CEDD574F97CDEE665998CDF26F5E
9ACDE7695A9CCDC651489CCDC651489ECDB54640A0CDD24E49A1CDF75D56A2CDCF5149A3CED6524BA6CDC04742A7CDB8443FA8CDB3433EAACDEC5952
ABCDBC4641ACCDA13C38AECDB3433EAFCDC04D45B0CDF5665AB2CDE9695AB3CDD75D51B5CDC7554AB7CDE26E5BB8CDD96B58B9CDD76254BACDE06355
BCCECB4F48BECDA73F3ABFCDC24B44C0CDB0413DC2CDB64540C4CDC25449C5CDE1715DC6CDC26652C8CDCC6F59C9CDE87A63CACDD16D58CCCDC44C45
CDCDBE4B44CFCDAC423DD0CDAC413CD1CDBA4B43D3CD9C3C37D5CD652020D6CD662020D7CD5C1C1DD9CD5C1C1DDACD612221DCCD642020DDCD651F20
DECD601E1FE0CD752C29E1CD722A27E3CD8E3A34E4CD884237E5CD8A473AE6CD814136E8CD753C31EACD784436EBCD844A3BEDCD743F32EECE774235
EFCD7D4738F1CD7B4939F2CD7E4B3AF4CD824B3BF5CE7A4838F7CD703F32F8CD7B4034FACD6E3A2FFBCD723F32FCCD7C4939FECD653A2EFFCD5C3329
00CEEA6D5D01CEE86C5C02CEE56C5C05CFDE655706CFD6615407CFD3615308CFD561540ACFBC54490BCEBF564B0DCEB350460ECEAB4B4210CF9D453D
11CEA2463E12CF9A443C14CE9C443C16CE9E453D17CF9E453D18CF9A443C1ACE9D453D1BCE9E453D1CCFCD5C501ECEEA685A1FCFEA6C5C21CFEE7F67
22CEEF8B6D24CFF1846925CEDD635526CED3544C28CFDF5B5229CFE75B532BCEC349442CCEDA534D2DCED7514B2FCEC54A4531CFD7514B31CEBD4440
34CE99303134CE99303136CE98313137CF952E2F39CFA334343ACF912C2E3CCECE4B463DCEBD42403FCE912A2D40CE932B2D42CE982E3043CFA83435
44CE9D313246CF902C2D48CE962C2E48CE962C2E4ACE992E304CCFD94D494DCFB8413E4FCFC345424FCE9B333251CFD9564E53CEF25F5654CFF9675B
56CEE1585057CFF66A5D59CFE16A595ACFFB75635BCEFC78645DCFFF806B5ECFFF826C60CFFF856E61CEEB7F6663CEDA5E5264CEEF645865CFFF625A
66CFCE4B4668CEA334346ACFA030326BCF9A2F306CCF922A2D6DCE8B292B6FCE942D2E71CFAD373772CFBE403E73CEE6565075CFF9665B77CFEA6256
78CFE9645779CFFF78667BCEFF846D7CCEFA7A657DCEED6D5D7FCFE6635780CFD95C5182CFDF635583CFDB5A5084CED6574E86CED24F4987CEF05E55
89CEDA524C8ACFCF4C478CCFE458508DCFDF574F8ECFFF716390CFF7605791CEFB716193CFE0554E95CEDD574F95CEDD574F97CEEF5E5598CFEB5952
9ACEDC5B519BCED1524A9DCFC2574A9ECFCC534A9FCFDC534CA1CFD14E48A3CED6524BA4CFE4564FA5CFC84A45A6CFC14742A8CEC84B45AACFA13B37
ABCEDA534CADCEB2433EAECFAF413CB0CFD4524BB0CFD4524BB2CFC45349B4CFEF6E5DB5CFC95B4EB7CFBF5348B8CFBD4D45B9CFEE6B5CBACFDF6154
BCCECB4F48BDCEAD3C3ABFCED1524BC1CFBF4F46C2CEDC5D52C3CFB44A42C4CED55E51C6CEAE5D4BC8CFB4634FC9CED8735CCBCEB44740CCCEA03E39
CECFA1403ACFCE9E3C37D0CEA13F39D1CFB1453FD3CF551B1BD4CF662121D6CF671F20D7CE5D1C1DD9CE622020DACE692323DCCF5D1D1EDDCF601F1F
DECF5D201FE0CF642322E1CF56201EE2CF853731E4CF8F4339E6CF8A4639E7CF88483AE8CF854539EACF713B30EBCE723F32ECCE824839EECF82493A
F0CF753E32F1CE7F493AF2CE814D3CF3CF87503EF5CF7F4B3AF7CF824B3BF7CE754636FACF703F32FBCF7B4034FCCF754134FECF703D31FFCF794637
00D0E36C5B01D0EA715F03D0E0675804D0D25E5206D0CE5E5107D0D15F5209D0B853480AD0B551470CD0AA4B420CD0AA4B420FD09E453D10D09B443C
11D09B443C12D09F453D14D09E453D15D09C443C17D09D453D19D09D453D19D09D453D1BD0A0463D1DD0CE5B4F1ED0E063561FD0CD574D21D0F37A64
22D0EF7E6624D0FA896D25D0F3806826D0E96D5C28D0E268592AD0D9554D2BD0C54C462CD0B7443F2ED0DE524D2FD0E1575030D0E3564F32D0D8534C
33D0B9403E35D087292A36D0A7363638D0982F3039D0A033343AD0A035343CD0B73E3D3ED0A136353ED0A1363540D076222442D09A2E3043D0AD3436
44D09C313246D09B303147D09D323248D0922C2E4AD0902B2D4BD0C346424DD0C544414ED0A237364FD0E2504C51D0DB615452D0DB665654D0F67D66
55D0FF866D57D0FF806958D0FF7A665AD0E86C5B5CD0F171605CD0F171605ED0FF73645FD0FF826D61D0FF897162D0E6685964D0E6585165D0DC514B
66D0DF504B68D09B30316AD08F2A2C6BD08026286CD07E23266DD08224276FD088252870D09D313272D0C1414073D0D9514B75D0EE5E5577D0E76055
78D0DA574E79D0F86E5F7AD0F4675B7CD0FF6E607DD0F979657FD0EE6B5C81D0EB6A5B82D0EF6E5D83D0D85A5085D0E35C5286D0CB4E4788D0D05049
89D0B8413E8AD09C32328BD0E959528DD0C74B458ED0FF685F90D0E0544E91D0B3413D93D0C8494595D0D14F4996D0D1534B97D0F2655998D0D7574E
9AD0DC544D9BD0D24F499DD0FE635A9ED0DD544DA0D0DA514CA1D0E6554FA3D0A43B38A4D0CE4945A6D0C94C46A7D0C24A44A8D0B6453FAAD0C84B45
ABD0C94F47ACD0B4453FADD0993935AFD0B5433EB0D0FA6359B2D0D2584DB3D0DE5C52B5D0BA5749B7D0D35D50B8D0E1574FB9D0CE544BBAD0D2564C
BCD0B5433EBED0B74540BFD0B0453EC0D0BB4C44C1D0CB5A4DC3D0DB6C59C5D0B9614FC6D0CB6E58C7D0BB6752C9D0A5493FCBD0A6413BCCD09E3F39
CDD0B05145CED0A9483FD0D099423AD1D0883330D3D0732726D4D06F2324D6D0601D1ED7D0581B1CD8D05C1D1EDAD0642020DCD05F1E1FDDD05C1E1E
DED05B201FE0D058211FE2D0913F37E3D0843F35E4D0813D33E5D091443AE7D0874438E9D089483BEAD0814136EBD07C3F34ECD0743C31EED0754234
EFD0854A3BF1D0744133F2D07B4235F4D0814A3AF5D0804D3BF6D07C4A39F8D07A4838F9D08B513FFBD0744536FCD0744033FDD0783F33FFD06F3A2F
00D1E56E5C01D1E2685903D1D6615405D1D5615406D1CF5E5107D1BB534908D2B04E440AD1AA4B420BD2A0463E0DD19F453D0ED19F453D10D19D453D
11D1A1463E12D29C453D14D29B443C15D19D453D17D19E453D18D19C453C1AD19F453D1BD19E463D1DD1AF4D441ED1D15C501FD1E7675921D1E46557
22D1E5685923D2BC4A4425D2EB715F26D2E6756028D1F26B5D29D2E96D5C2BD1E059512CD1C84C462ED29332312FD28D2C2D31D2D8524C32D2E65952
34D1CB4C4734D2DD564E36D1A3353538D2F15D5539D1AE3B3A3AD2C94A453CD1B33E3C3DD1E4564F3ED1C94A4540D1962F3042D2952D2F43D1912A2D
44D1B23B3A46D195303047D1A2353549D2D1554C4AD2BB44404BD1C54A444DD2D8524B4ED2C1454150D1F45F5752D1EE7C6552D1EE7C6554D1DD6F5B
56D1FF806A57D1FF836C58D1F273605AD1FC7B665BD1EF6B5C5DD1E260545ED1E65D535FD2FA736261D2F3705F62D1FF796764D2F55F5765D1B63F3C
67D2D24B4768D19C31326AD29C33336BD2A535356CD2942F2F6ED28B2A2B6FD1711F2270D27B212572D1CD484574D1E75F5475D2EB675976D1D9554D
78D2DD574F79D2E86F5D7AD1EA61567CD2FF70627DD2F05F567ED1E6695A80D2F3685B82D1DB5A5083D1ED5D5485D1F3645986D2E2554E87D2B9433F
88D28F2F2E8AD2922C2E8BD1B13B3A8DD1D24D488FD2EC595290D2B23D3B91D1CD4D4792D1D14D4894D1B9433F96D2A83D3997D1DA534C98D1E86055
9AD1CF524A9BD2B148409DD1C247439ED2CA49459FD1F45A54A1D2C84B45A2D2DD544DA3D1CF4F49A5D1D4524BA7D1DE584FA8D2E45C52AAD1D4534B
ABD1D4564DACD2A33E39AED1AD433DAFD1C64A45B1D2F75E56B2D1CD4E48B4D2C8554BB5D1BE4F46B6D1B84741B8D2BC4641B9D2C14B45BAD2C04843
BCD1AF413DBED2CB544ABFD2C54E47C0D2C5564AC2D2B64942C3D2E67660C4D2D5795FC6D2CE7A5FC7D1B86752C9D18A4237CBD2AE4F44CCD29F453C
CDD1BF594BCFD2A1493ED0D28B3230D1D1822D2CD3D2651E20D4D1651E20D6D2551B1BD7D1661F20D9D2642020DAD2611F1FDBD1611F1FDDD2581E1E
DED254201EE0D1742D29E1D1813730E2D1935040E4D2814538E6D2853F35E7D1883F35E8D1844136EAD18A493BEBD288483AECD2844538EED2713B30
EFD2753C31F1D181493AF2D2834A3AF4D1884B3CF5D27E4437F7D2824C3BF8D17F4B3AF9D27C4A39FBD27A4838FCD1744636FED1794034FFD1764134
00D3D7625401D3D2605302D2D6625404D3BB534905D3BA534907D3A94B4109D3A1473E0AD3A2463E0BD39F453D0DD39B443C0ED3A0453E10D39E453D
11D29F453D12D39E453D14D39D453D15D39E453D17D39D453D18D29F453D19D3A449401BD3A74A411CD3AD4D431ED3AB4C431FD3AD4D4321D3E16155
22D3BC4C4524D3A03F3A25D3E25F5426D3EC6D5D28D3E0695929D3E369592BD3EC74612CD3E666582ED29332312FD3B9474130D2A93A3932D3D7524C
33D3F4605735D2F7605836D3F25E5638D3E55B5239D3FA655A3AD3EC5A533BD3E556503DD2D04D483ED3F4615840D29E343342D3C6474343D3CA4945
45D3C6464346D3B93F3E47D3B73E3C49D3CB4B464AD3C345424CD3E2554E4DD3D1514A4FD3E2575050D3E5595151D3F5786453D3DE7D6354D3E77E65
55D3FF856C57D3EF7B6458D3DD6C5A5AD3F381685BD3FC7F685DD3EC715E5ED3E061545FD3F3685B60D3FF6F6162D3FF796964D3E2575066D3F3685B
66D3F3685B68D2E3544E6AD3DE544E6BD3F35F576CD3DA504B6ED39C32326FD38E2A2C71D397303072D3972E3074D3F9635A75D3E85E5476D3DE5A51
77D3E0554E79D3FA7C667BD3E467587CD3F0685B7DD3ED63577FD3E6605580D3EE615782D3EE605683D2E2585085D3D24E4986D3A0363587D3D24F49
89D3C346428AD3B0403C8CD3D84E4A8DD2C146428ED3BC444090D39E343392D394313092D394313094D2C4474396D397333297D2A53D3998D3D14D48
9AD3E457509BD3E3564F9DD3CD4C479ED3C94C46A0D3D95B50A1D2C84B45A3D3F15D55A4D3EA5952A5D3BA4641A7D3E1554EA8D2E45C52AAD3E85952
ABD2C64F47ACD3BF4A43AED3B94842AFD3CB4D47B0D2C74C46B2D3FF6D61B3D3CC544AB5D3AE403CB6D39C3634B8D3B2423DB9D3A33F3ABAD3BE4E45
BCD3BD5348BED3D15D50BFD3CF6353C0D3BF584BC2D3A25042C3D3DD8064C4D3C37359C6D3BB6953C8D3DB7B61C9D3D2745CCAD3C26452CCD3B55246
CDD3D0705ACFD388332FD0D36F2524D1D36C2223D3D3601D1ED4D3621E1FD5D2521A1AD7D35B1D1DD9D3622020DAD3682423DBD3622121DDD36F2A27
DED254201EE0D38B4037E1D38B4137E2D3813F34E4D3955141E5D27A3D32E7D3884237E8D28C4137EAD3874237EBD3894539EDD2814236EDD2814236
F0D3733B31F1D27C4537F2D3734033F3D383493AF5D3784335F6D3764033F8D37C4738F9D387513FFBD37F4B3AFCD28B513FFDD3814B3BFFD3744636
00D4CE5F5102D4C0574B03D5B3504604D4BF564A06D4AC4C4307D5A1463E08D59E453D0AD49F453D0CD49E453D0DD4A0453D0ED49D453D10D59C443C
11D49D453D12D49E453D14D49C453D16D4A0453D17D5A94B4219D4AC4C4319D5AA4B421BD4AC4C431DD4AE4D441ED4AA4B421FD4A84A4120D59E453D
22D4D0584E24D4B0443F25D4B2464026D4E56B5B28D4EC726029D4EB6A5B2BD4EB6A5B2CD5E25F542DD4F46A5C2FD5E95F5530D4DD564F32D4A83B38
34D4E3595135D5E6595136D4F25E5538D4FF645B39D4F05F563BD4E2564F3CD4BB43403ED4E559513ED4E5595140D4F2635941D5DB534D43D4B8403E
44D59C313246D4BE424047D4B13C3A49D4E0564F4AD4C949454CD5D9554D4DD5E264564ED5D9554D50D4FF7A6951D4FB766352D5FF8F7454D5EA8267
55D4DD786057D4F8766358D4EB6E5D59D4F872615BD5FF8C6F5DD4F47C665ED4F9726160D4F26A5C61D4F7685C62D4FB655A63D4FA615865D4CC4D47
66D4E65A5268D4FF78666AD4F56B5D6BD4FF7E6B6CD5F4685B6DD4EE5F556FD49D343370D4BB3E3D72D4BF424074D4DD534D75D5F45C5576D4ED5952
78D4ED635779D4E876607AD4F8866B7CD4EE705E7DD4E45F547FD5CF5E5080D4EE695B82D4F16F5E83D4DD655685D4D14D4886D4B9403E87D5CD4B46
88D4942F2F8AD4C045418BD4CD4D478DD4EB5A538FD4B23B3A90D4AF3B3A91D498333292D480282994D4A3353596D4AC373797D5A1363599D4A83B38
99D4A83B389CD59C34339DD49A34339FD5C44944A0D4CA4C46A1D49D3936A3D4BA413EA4D4E95650A5D4A33937A6D4D24B47A8D4CA4D47A9D4D3524B
ABD4BC4842ACD4CC534AAED4A23E39B0D4BB4541B0D4BB4541B2D4A03634B4D4852B2BB5D4782526B7D4923431B8D5A23D38B9D5AD3F3BBBD4C65148
BCD4C85A4DBDD4C95B4EBFD4C26150C0D4C96452C2D4CC6755C3D4D67B61C5D4C56F58C6D5CC6E58C7D4CA6955C9D5D26B58CAD4B15547CBD5A44E41
CDD4C25D4ECFD4722726D0D45F1E1ED2D56F2123D3D45E1D1ED4D4651F20D5D4621F1FD7D54F1A1AD9D56E2726DAD46B2625DBD57A2E2BDCD4742B28
DED580352FE0D499483DE1D48B4037E3D4813F35E4D492463BE5D4944C3EE7D47B3E33E9D4813D33EAD492453AEBD4874036ECD4854337EED58C483B
F0D4814337F1D46E392EF3D4723F32F3D5753C31F5D482493AF6D5854B3BF8D4824638F9D47F4739FBD57E4839FCD47C4A39FDD47C4839FFD48B513F
00D6B9534802D6B24F4503D6AC4C4304D6A84A4105D6A0463E07D5A1463E08D69C453D0AD59A443C0BD59F453D0CD69E453D0ED69E453D10D69C443C
11D69C453D12D69D453D14D69F453D15D59F453D17D5A94B4218D6AA4B421AD6B652471BD5B350461CD5AE4D441ED6A0463E20D59E453D20D69C453D
23D6AE484123D6AE484125D6BD4B4527D5E15E5328D5ED64582AD6DE5C522AD5D4564D2CD69B36342DD6B3413E2FD6D6564D31D6D1524B32D5F05D55
33D6DA554E35D6D9534C36D6DE554E37D6D9514C39D6E558513AD6DB534C3CD6D9534C3DD6E358503FD6FF736440D6E55C5341D6C4474343D59E3433
44D59C313245D6B43C3B47D6E2554F49D6D449474AD6FF7D6B4CD6FF76654DD6FF8A714ED5D9554D50D6FF856E51D6F9776453D6FF8F7254D5EA8267
55D5E5766057D6F96B5E59D5FC80695AD6FC79655BD5FF8C6F5DD6F1856A5ED6DE765F60D6E2685861D5D55A4F62D5FF6F6164D6F36F5E65D6EC695B
67D6FF746468D6F36D5D69D6FF876F6BD6E267586CD6E66A5A6ED6DA564E6FD6E75E5471D5B13D3B72D6EB575173D6F5605775D6FD6E5F76D5E85B53
78D6D65C5079D6E4705D7BD6FF7C677CD6FC75637DD5FF79677FD5CF5E5080D6E96D5C82D6E15C5283D6EB5E5485D5CE4F4886D6C84D4687D5CD4B46
88D6EE5F558AD685292A8CD5F05D558DD6C54D468FD6AB3C3990D5AC393891D5A6373693D6CC484595D6922E2E96D6B13D3B97D692303098D5C14542
9AD69E32329BD6AC3D3A9DD6C84A459ED6E3564FA0D5BC4741A1D6AD3F3BA3D5B3423EA4D6CA4E47A5D6CD5049A7D5F25F56A8D6FF665DAAD6C24B45
ABD5D2574DACD6D56253AED5AC443DAFD6AA3B39B1D68B2D2DB2D6902F2FB4D6772727B5D6882E2DB6D69D3634B8D6993935B9D6BF4842BBD5C15248
BCD5DB5D51BED6C35F4FBFD6A95445C0D6E48266C2D6C7725AC3D6CD7B5FC5D5C16854C6D5CC6E58C8D6D26756C9D69F403ACAD691493CCCD68E3E36
CDD6852D2CCFD5782827D0D6611E1FD1D65E1D1ED3D6571C1CD4D6531B1BD5D6551C1CD7D65B1F1ED9D56E2726DAD67E302CDBD6742B28DDD57A302C
DFD6833E34E0D6893E35E1D69A4A3EE3D68E4339E4D6894036E5D68B4438E7D6984C3FE8D57C4034E9D67E4236EBD6843F35ECD691443AEED6854237
F0D5834438F1D688473AF2D6814136F4D6723B30F5D6743D32F6D6733F33F8D6814939F9D6794235FBD686493BFCD586503EFED67E4B3AFFD67C4A39
00D7B3514601D7AA4B4203D8A1463E04D7A0463E05D79C443C07D799443C09D79F453D0AD79D453D0BD79C453D0DD79D453D0ED79D453D10D79E453D
11D79C453D12D79D453D14D7A4494015D7AB4C4217D7AA4C4218D7AE4D431AD7AD4D431BD7B852481CD7A3473F1ED79F453D1FD89E453D21D79E453D
22D79D453D23D79B413B25D7A03F3A27D7B3474128D7A63E3A2AD7DC5C522BD7CB4F492CD7DC58502ED7AA3F3B2FD7AF433E30D7DB5B5132D7CF5049
34D8AC3F3B35D7D4514B36D7C74A4538D7CC4C4739D7E0564F3BD7E0564F3CD7E1564F3DD7D6524B3FD7FF6A6040D7FB635941D7B83F3D43D7C94844
44D7B33E3C46D7F35C5547D7E4554F49D7EA57514AD7F85F574CD7E764574DD7F06D5D4ED7E06C5A4FD7F4716051D7FF866E53D7FF8D7054D7F0896B
55D7FF917457D7DF645659D7FF7D695AD7FF836D5BD7EE73605CD7FF9D7D5ED7E478615FD7ED796361D7FF806A62D7F97C6664D7F67C6665D7EC7561
66D7E66D5C68D7FF897069D7F97D666BD7ED73606DD7DB564E6ED7F264596FD7E4615570D7E15C5272D7D6504A73D7E95D5475D7F4716076D7FF7B67
78D7E9685A79D7E7705D7AD7E875607CD7FB6D5F7DD7F3685B7FD7DF605480D7FD6D5F82D7F2635883D7FF716484D7E8675986D7EC5B5388D7D8524B
89D7C045418AD7852A2A8BD7A036358DD7DC544D8FD7C04F4690D7A43A3792D7A1353493D7A0353494D77F2A2A96D7A7373797D7B2413D99D7B2403C
9AD7D04E489BD7D4504A9DD7BA46419ED7DE534D9FD7D14E48A1D7D1524AA2D8E36A5AA4D7CC574CA6D7C74F47A7D7E25A51A8D7D34F49A9D7FB6B5E
ABD7C05147ADD7B1433EAED78F2E2EB0D7822829B0D7822829B2D7AD3B39B4D7B2453FB5D7A9483FB7D7C65048B8D7AD403CB9D7A13D38BBD7D0574D
BCD7B64942BDD7A6443DBFD7CF6D58C0D7E18467C2D7D07B5FC3D7BA6651C5D7D16454C6D7D2755DC7D7B95C4CC9D8D25C50CAD7B65D4CCCD7792928
CDD7732726CFD75A1C1DD0D8611E1FD1D85E1E1ED3D7611F1FD4D7571D1DD6D76B2624D7D7792C29D9D79E3F39DAD7702A27DBD7692825DDD796433A
DED78B4238E0D7823E34E1D7873D34E3D794463BE4D793463BE5D7884036E7D7884136E8D798483DEAD785483AEBD77A3C32ECD7884237EED791443A
EFD7874237F1D78D493CF2D88D493CF3D7804035F5D76E392EF7D7733F32F8D77F4638F9D782493AFAD77F4638FCD8784335FED77F493AFFD7844F3D
00D8AB4C4201D9A0463E02D8A1473E04D99C443C06D89B443C07D89F453D09D89F453D0AD99D453D0BD89F453D0DD99C443C0ED89E453D10D99F453D
11D8A0453D13D8A5494014D9A84A4116D9A94B4216D9A94B4218D9AE4D441AD9A0463E1BD8A3473F1CD99D453D1ED99E453D20D89F453D21D99D453D
22D9A0463E24D89C423B25D9C7584D27D9AF464028D9B648422AD9EE685B2BD9F36E5E2CD8D6584E2ED8D0534B2FD8BC454131D9AE403C32D9AB3D3A
33D8A1393735D8D1504A36D9DC554E38D9DA544D39D9E95C533AD9ED5C543CD9C449443DD9A235353FD8E95B5340D9C7494542D8E2554F43D8DA524C
45D9E8585146D9F5635848D8F05E5648D8F05E564AD8ED59524BD9DA514C4DD9FF77654FD9F1786350D9FF8F7452D9FF917552D8FF806A54D9F98068
55D9F6766356D8F17B6459D8C45D4E59D8C45D4E5BD9DE564E5DD9FF78675ED8EE85695FD8DD755E61D9E9836863D9FD947364D8E0765F65D8EF8A6C
67D9F8736168D8EE6E5D69D9FF78656BD9F777636CD9F76C5E6ED9FF7E686FD9D7675671D9FD806972D8E2625573D8EE655975D9EF705F76D8F26F5F
78D8E46B5A7AD8F66D5E7AD8F66D5E7CD8E067587DD8EB5F557FD8F1655980D8CE504982D8E8575083D8EC605684D9FF716386D9E0554E87D9DF534D
89D8ED58528AD8AE3C3A8CD8C949458DD8ED5A538FD8DB584F90D8A0383692D9A7363693D8B13C3A94D9A73C3995D9A73A3897D8E85B5398D8C44A44
9AD8DB514B9CD9AE3D3A9DD8C549449ED8C14642A0D8DC534DA1D9DE6858A2D9F57863A3D9D15D50A5D9C65A4DA7D8B3463FA8D8D15049AAD9D9524B
ABD8F46E5EACD8BB4842AED9B2413DB0D99F3A37B1D9BA4641B2D8D9534CB4D9CC524AB5D9F27260B6D8CE594EB8D8B54841B9D9D25E51BBD8C65F4F
BCD8CE6051BDD9D56C59BFD9D06E59C1D9B6614EC2D9DE8165C3D8B36550C5D8BD6953C6D9D36C58C8D9B75649C9D9BC4A43CAD8AA5345CCD9652020
CED85F1D1ECED9661F20D0D95A1D1DD1D85E1E1ED3D86C2323D4D9602120D5D8702625D7D9973F38D9D87B2E2BDAD97E342FDCD8883832DDD9883933
DED8964239E0D98A4037E1D995483CE3D9833B33E4D9904339E6D998473CE7D9893F36E8D98B4137EAD995473CEBD88F4E3EEDD97B3F34EED97F3D33
EFD893453BF0D994473BF2D9844036F3D88A483BF5D988473AF6D9814136F8D9713A30F9D8754234FBD87F4739FCD8784335FDD97C4436FFD87A4537
00DAA1463E01DA9E453D03DA99443C05DA9E453D06DA9D453D07DA9C453D09DA9D453D0ADA9D453D0CDA9E453D0CDA9E453D0EDA9E453D10DAA0463E
11DAA94B4212DAAE4D4414DAAB4C4216DAAE4D4417DAAC4C4318DAA74A4119DA9F463E1BDA9C453D1CDA9C453D1EDA9E453D1FDA9E453D21DAA0463E
23DAA3483F24DAAD4D4325DAB8534826DAD6605328DAB84C442ADAC851492ADAC851492CDAF378642EDADE61542FDAEA665930DAB4433F32DAAD3E3B
33DA9E363534DA9A353336DAD3514B38DADE554E39DAE65A523ADAEE60563CDAE95E543EDA9F33333FDACB4C4740DACE4D4841DADC524C43DACA4D47
44DAE4575046DAFA635947DAF3695B49DACE4D484ADACF4E484CDADF544E4DDAFF71624EDAEF6D5D50DAED776251DAF77D6752DAEB756054DAFA7664
55DAF4776357DACF655459DAF87A655ADAFE71615BDAC14F465DDAEE6A5B5EDAED6E5D5FDADE6F5B61DAFF856D63DAFEA57C64DAF7977465DAE98669
67DAED715F68DAEA6A5B6ADAED73606BDAF36E5E6CDAEF715F6EDAF874626FDAF0766270DAFF876E72DAE35F5473DAE75D5475DAED665976DAE66155
77DAF8685C79DAF76B5D7ADAEF62577CDAF36A5C7DDAE159517EDAEA5D5480DAD04F4982DAD9524C83DAEA5D5484DAE1585085DAD34F4987DAE1524D
88DAE6554F8ADAC145418BDAB33E3C8DDAC846438EDAE3534E90DAAD3C3A91DAB43F3D93DAB33B3A94DABC413F96DAD7514B97DA95343299DA9D3433
9ADA8F2F2E9CDAA239369CDAA239369EDADC544DA0DAD3524BA1DAF05F56A2DADF6255A4DAD85C50A5DACD594EA7DAC55148A8DAC6574BAADA7C2E2B
ABDA963734ADDABC4541AEDAB2443FAFDAB2453FB0DAC45047B2DAA9443DB3DAD86254B5DAD45A4FB6DACF564CB7DAC6564BB9DA9E473DBBDADE6D5B
BCDADA6D5ABEDAC56351BFDACB6D57C0DACB6855C1DAD66756C3DAD06F59C5DAC86251C6DAAE4B41C7DAD26C58C9DA9C3C37CADA792928CBDA621F20
CDDA5D1D1ECFDA6C2122D0DA611F1FD2DA6A2423D3DA632321D4DA622422D6DA7C2F2CD7DA702D29D8DA772E2BDADA702E29DBDA7E342FDDDA843731
DEDA893933E0DA944138E1DA8A4037E2DA92473BE4DA813B32E5DA8E4238E7DA99483DE9DA894036EADA824035EBDA8F4439EDDA915140EEDA7D4135
EFDA7B3D33F1DA90443AF2DA8E4238F3DA864237F5DA8D4A3CF6DA8A493BF8DA814337F9DA6E392EFBDA743F33FCDA7B4537FEDA804739FFDA764134
00DB9E453D01DB9C443C03DB9F453D05DB9F453D06DB9C453C07DB9F453D08DB9D453D0ADC9C443C0BDC9D453D0DDB9D453D0EDB9F453D0FDBA34840
11DBAD4D4312DCAC4C4314DBB7524715DCB4504617DBA94B4218DB9F463D19DB9F453D1BDB9C453D1CDC9E453D1EDC9F463E1FDB9E463D21DCA34840
23DBAD4D4324DBB8524825DBBA534927DBD9615428DBDF645729DCE16B5A2ADCBF50472CDCEF715F2EDBF275622FDCC64E4730DBE25B5232DBA53B39
34DCD3514B34DCD3514B36DC99343338DBD5524B39DBE65A523ADCE459513CDCDF5B513DDCEF5D553FDCAD3C3A40DBD14E4941DBE95A5243DCE0554E
44DCF35D5546DBE2575047DBF7736149DBE562564ADBD04F494CDBB4403D4DDBE95A524FDBE2695950DBFF766551DBF87B6652DBEA715E54DBEC6E5D
56DBF9856B57DBF77C6659DCEC615659DBEB6B5B5BDBFF76685DDBED73605EDCFF8A705FDCFF8C7161DBFF937462DBFF8F7163DBF8967465DCE66E5C
67DCEB695A68DBFA72616ADCFF816E6BDBEC76616CDBEE72606DDBE7715E6FDCFF826B71DBFF816A72DBF5746274DCEB625775DBD85A5076DBF16C5D
78DBF46B5D79DBF263587BDBE55D537CDCE15C527EDBED60567FDBF46A5C80DBD2514A82DBC1514783DBFD6B5E84DBD2504986DBCA4A4587DBC24542
89DBD94F4A8ADBAF3E3B8BDCA033338DDBC748448FDC952F3090DBB9413E91DBBE434093DCEB595294DBCF494695DBC6494497DCA1363598DB9B3433
9ADB9C36349BDBB1413D9CDBB5433E9EDBE45750A0DBCA4E47A1DCB2433EA2DCAE3F3BA4DCC64B45A6DBED695AA7DBCD5D50A8DCC04C45AADCDD5D52
ABDBA03C37ACDBB6453FAEDBCB554BAFDBD4534CB1DCD8705BB2DCCA6654B3DBD16353B5DBC96050B7DCD0735BB8DBD6725CB9DBD5705BBADBAB5345
BCDC974D3FBEDBF37A64BEDBF37A64C0DBD36856C2DCE0765FC3DBD3715BC4DCB85749C6DCCA5C4FC7DBBE4E46C9DB772B29CADC602020CCDC5C1D1E
CDDB621F1FCFDC642020D0DC702424D1DB541D1CD3DC6E2926D4DC672524D6DB893430D7DB79302CD9DB833530DADB75302BDCDB7E342FDDDB833731
DEDC843731E0DB863932E1DC863932E2DC933F38E4DB8E453AE5DC90463BE6DB904439E8DB99483DEADC8C4238EBDB854136ECDB8F453AEEDB915141
F0DB7A3D32F1DB874137F2DC874136F4DB874136F5DC883F35F6DB8D4A3CF8DC88483AF9DB824337FBDB753C31FCDB763E33FEDC723E32FFDB814839
00DD9F453D02DD9E453D03DD9D453D04DD9C453C06DC9D453D07DD9C453C09DD9D453D0ADD9F453D0CDD9F463D0DDDA84A410EDDAC4C430FDCAB4C42
12DDB4504613DDAC4D4314DDB7524715DDA74A4117DD9E453D18DD9E453D1ADD9E453D1BDC9E453D1CDD9F463D1EDDA0463E20DC9F463E20DDA34840
22DDB8524824DDBC554925DDB8534826DDBA534928DDDD665729DDE56F5D2ADDE66C5C2CDCEF715F2EDDF06D5D2FDDF16F5F30DDCB524A32DCA93E3B
34DDB5443F35DDDA574E36DDBA454038DDAC3D3A39DDD2514A3ADDE75A523CDCDF5B513DDDCF514A3FDDDD554E40DDB2413D42DDE7555043DDD6514B
44DCF35D5546DCED615747DDEB6B5C49DDF778644ADDF66B5D4CDDB03E3B4DDDA336354EDDA638374FDDDE514C51DDFE645B52DCFF836F54DDFF7061
55DCF4726057DDF4726058DDFD77645ADDF46E5E5BDDF172605DDDD162535EDDEC725F5FDDFFA38061DCFF8E7163DCFF8C7064DDED776265DDCC584D
67DDE15A5168DDFF716369DCFF7B676BDDF86E5F6DDCEE725F6EDDF26B5C6FDDEC685A71DDFF7B6A72DDF4675B73DDD65A4F75DDE9715E76DDC9564B
78DDD4584E79DDE45D537ADDE45A517CDDE966587EDDF763597FDDDE574F80DCDB574F82DDD7514B83DDF35D5585DDB9484286DDD9544D88DDB94440
89DDAD3A398ADC962F308CDDC346428DDDD8504B8FDDA1393690DD9F323391DDB13B3A93DDBD474294DDA93A3895DDD24C4797DDE9615699DDF77C66
9ADDE3705D9BDDDF66579DDDD5564D9EDDE559519FDDD9524CA1DDA43836A2DD8D312FA4DDD8534CA5DDD65A4FA6DCE45F54A8DDA4453DAADDB24D43
ABDCDE5F53ADDDCF6855AEDCB65548AFDCD76A58B1DDD7765EB2DDE08366B3DCDF745EB5DDE27D63B7DDC36E57B8DDBD6853B9DCCB6453BADDEB8167
BCDC974D3FBDDCB65D4CBFDDB35849C0DDD96E5AC2DDC96050C3DDB25949C4DDA1493EC6DDAC473FC8DD7B2B2AC9DD7A2B29CADD652021CBDD601F1F
CDDD611F20CEDC621F20D0DD7F2D2BD2DD82312ED3DD6B2825D4DD7B2D2BD5DD80302DD7DD7E342ED8DD7E342FDADD7F342FDBDD863731DDDD6D2C28
DEDC843731E0DD813530E1DD893933E2DD853832E4DD8D4137E5DD8D453AE7DD7F3B32E8DD8D4138EADD93453AEBDD90443AECDD884036EEDD854035
EFDD9A473CF1DD904E3FF2DD7A3E33F3DD813D34F5DD94473BF6DD8B4037F7DD854136FADD89483BFBDC7C3F34FCDD814337FEDD743C31FFDD753F33
00DE9F453D02DE9C443C03DE9E453D04DE9D453D05DE9D453D07DF9C453D09DE9E453D0ADE9F453D0BDE9E463D0DDEAE4D440EDEA84A4110DEAB4C42
11DEAE4D4413DEBB544914DEA3483F16DE9E453D17DE9E453D18DF9D453D1ADE9E453D1BDE9F463D1CDE9F463D1EDE9F463D20DEAD4D4320DEAD4D43
22DEBB544923DEBC554A25DEBA544926DED3605327DEDD655729DFE46B5B2BDEE76E5D2CDEE6695A2EDEE765582FDFE9665930DEF3776332DED9584F
34DEC84E4734DFBD484336DEE55C5338DEAA3C3939DEBF46423ADEBD47423CDEDA584F3DDEE65F553FDEA93C3940DED8534C41DEDC554E43DEC24542
45DEDE584F46DFFF706247DEFF6E6049DEF3675A4ADEE764574BDEEF5D554DDFA234344EDE9E333350DFB23C3A51DEE9585253DEC64A4554DED34F49
56DFC7474357DEFF6D6259DEF460575ADEFF6C5F5BDFF5685B5CDFFF7E695EDED46F5A60DEFD907161DEF9836A62DEF27D6563DEF87B6665DEDA5F53
67DECF524A68DED1504969DEFF6A5E6BDFF75F576CDEE76F5D6EDEE8695A6FDFFF706271DFEB6C5C72DEF86D5F73DEF8766375DFF36E5E77DEE56155
78DFE65F5479DFEE5E557ADEF06F5E7CDED85C517DDFED6E5D7FDFE76D5C80DED35C5081DEDE595083DFE05D5285DEEA655886DEDF585087DEDE554E
88DED8524C8ADFCE4E488BDED44E498DDFAC3A398FDEC0474290DEDE514C91DF9D323393DFED5B5494DED9554D95DEDA5B5097DEDD5C5198DFD2594E
9ADED85F529BDEE75F549CDFD7534C9EDED8514BA0DEB84540A1DED15049A2DFD45D50A4DFCE5D50A5DEE16557A7DED76253A8DEC1584BAADED66A58
ABDEDD765FACDECC6F58AEDEF49974B0DECC765CB1DFE16B5AB2DFCC6151B3DEBD5D4DB5DFC57058B7DECF775DB8DEB06951B9DFB0604DBBDED3715B
BCDFCE775DBDDED88064BFDEA05545C1DECD6E58C1DECD6E58C3DEED7963C5DE7E332EC6DE883430C8DE662322C9DE6C2223CADE672121CCDE6C2223
CDDE6A2223CEDE6C2323D0DE802E2CD1DE722927D3DF6E2B28D4DE692725D6DE73302BD7DE76312CD9DE7E342FDADF7F352FDCDE863731DDDE75302B
DEDE6D2C28DFDF6D2C28E1DE80352FE2DE883933E4DE933F37E5DE8F4238E7DE964A3EE8DF994C3FE9DF833D34EBDE94463BEDDF97473CEEDE904439
EFDE813E34F1DE944C3EF2DE8E4E3EF4DE7C3D33F5DE843E34F7DE8F4339F8DE864237FADF844136FBDE8B4A3BFCDF89483AFEDE733B30FFDE753C31
00E09C443C01E09D453D03E09C453C04E09C443C06E09D453D07E09F453D09DF9F453D0AE0AB4C420BE0AD4C430DE0AA4B420EDFAB4C430FDFA94B42
11E0A74A4113E09F453D14E09F453D15E09B453C17E09D453D18E09E453D19DF9E453D1BE0A0463E1CE09F463D1EE0AD4D431FE0B8524820DFB85248
22E0B7524823E0BA534925DFD2605326DFDB655628E0E46B5B2AE0E56F5D2BE0E878622CE0E5725F2DE0DD64562FE0E56D5C30E0E7675932E0F47361
34DFBD484335DFB9474236E0E86A5B37E0C84F4839E0E864573BE0DF574F3CE0B6433F3EE0E257503FE0D8544D40E0D4524B41E0A5393743E0F05E55
44E0DA584F46E0FA6B5D47E0F86A5D49DFC549444ADFDE554E4BDFDD554E4DE08D2C2D4EDF912E2F50DFB23C3A51E099323253DFCF4D4854DFBD423F
55E0BA423F57E0A5363658E0DF524D5ADFD24F495BE0F56F5F5CDFFF7E695EE0F277635FDFFF856D61DFF47D6662E0FF756464E0D3605265E0FF7565
66E0FE796668DFD5514B69DFCD4D476BDFF75F576DE0E35B526EE0FD6A5D6FE0FF756570E0FF6D5F72DFF4716073DFEE6B5C75E0E35B5276E0FF6E60
78E0F05C5479E0DC574F7BE0F478637CE0EA6F5D7DE0F274617FE0EC6B5C80E0E8695A81E0F16C5D83DFE05D5285E0D9524C86DFE0574F87DFDB554D
88DFCB4E478AE0C84A458CDFA63A388DE0B5403D8FE09B2F3090DF99323291DF9D323393E0F15D5594E0E4625596E0E55D5397DFC8504899E0C04F46
9AE0CD564C9CE0D9574E9CE0D9574E9EE0CA4F489FE0D1544CA1E0DE6456A3DFE46356A4E0D96857A5DFCA5D4FA6DFDA6656A9DFE57D63AAE0D5775E
ABE0DA775FACE0E5705DAEE0E96E5DAFE0DE705CB0DFD86957B2E0D06F59B3E0DB7960B5DFC57058B6E0D47E62B8E0B66751B9E0BB6651BBE0C26C56
BCE0CF755CBDE0E08567BFE0C8735AC0DFB35D4CC2DFC56653C3E0CF524AC4DFC55047C6E0712A27C7E06E2525C9E05D1F1FCADF692122CCE0642121
CDE06D2424CFDF752928D0DF6C2826D1E0702927D2DF762B29D4DF712F2AD6E073302BD7E07A332DD9DF80352FDAE0823530DBE0813530DDE081342F
DEE0863731E0DF7E342FE1DF863832E2E0873832E4E0873932E6E0913E37E7E0914339E8E08B4338EAE0823D34EBE0863C34ECE097473CEEE098473C
EFE0893F36F1DF90453AF2E08E453AF4DF7D4235F5E0834739F6E07A3C32F8E0813D33F9E094463BFBE0844036FDDF864639FEE089483AFFDF7C3F34
00E19D453D01E19D453D03E19D453D05E19F453D06E19F453D07E19F463D09E2A74A410AE1AA4B420CE1AA4B420DE1B853480EE1AE4D440FE1AA4C42
11E1A0463E12E19E453D14E19B453C16E19D453D17E19E453D19E1A0463E19E1A0463E1BE2A449401CE1A448401EE1B852481FE1BD554A20E1BC554A
22E1B9534823E1CD5D5025E1E0685926E1D3605328E1E56F5D29E1E5705E2BE1E775612CE1E6725F2DE1E876612FE1E4675831E1E8685A32E1D5594F
33E1E15E5435E1D4574E36E1B8464137E1B8474139E1E75D543AE1E45C533BE1E85E543EE1E75C533FE1CC4F4840E1D0514A42E19A353443E1C34743
44E1D4514B46E1E5655847E1E0605449E1E764574AE1F9645A4CE1BC46414DE1C549444FE1D74F4A4FE1D74F4A51E1D7544C52E1D7524B54E1902E2E
55E18B2C2D57E186282A58E1B23E3C5AE1FE6C5F5CE1F4685B5CE1F4685B5EE1D9584F60E1F76A5C60E2E75D5362E1FD706163E1FD786565E1E55F54
66E1FA6B5D68E1D2514A6AE1DC59506BE1FF7D6B6CE1C74E476EE1F6655A6FE1FF726371E1E3575072E1D6504A73E1E3575075E1EA635776E1E35B52
77E1E85B5279E1F16A5C7AE1EE76627CE1EC76617DE1F378637EE1EC725F81E1F1635882E1F7635983E1EB5B5384E1CA4F4886E1F4605787E1F96158
89E1E2544E8AE1C849448BE1B8433F8DE1C749448EE1AC3D3A90E18C272A91E1902E2E93E1F1625894E1FF766596E1D75E5297E1F26D5D98E1E66457
9AE1EC6F5E9CE1BC52479DE1D962549EE1D65F52A0E2E5715DA1E1E3735EA2E1EE7360A4E1D86756A5E1E36F5CA6E1D56E5AA8E1EC8368AAE1D46D59
ABE1BC584AACE1CA594DAEE1D56C59AFE1D8755EB1E1E17E64B2E1E98569B3E1EC876AB5E1E08567B7E1C9745BB8E1C9765CB9E1CD6E59BAE1DF7D63
BCE1C7745ABEE1E18C6BBFE1E38B6BC1E1AF5D4BC2E1C4594CC3E1BB4842C5E187322FC6E1722A28C7E1692323C9E1612020CAE1632121CBE1692323
CEE16D2725CFE1722A27D0E1732928D2E180342FD3E1833530D4E1883732D6E1722F2AD7E1722F2AD8E179322DDAE176312CDBE1843631DDE1933C36
DEE1823430E0E175302BE1E16D2C28E3E1873832E4E17D342EE5E1873932E7E18F3E36E9E18B4338EAE19B4C3FEBE1813D34ECE1853C33EEE199463C
F0E18B4036F0E18B4036F2E1874237F3E18C4439F5E1915040F6E18D4D3EF8E1833E34FAE194463BFBE18C4137FCE1854237FDE1884539FFE18A4A3C
00E39D453D02E29E453D03E29C453D04E29E453D05E3A1473F07E3AE4D4409E2A74A410AE3AD4D430BE2AE4D440DE2AE4E440EE3A84B4110E29F463E
11E39C453D12E29D453D14E29F453D16E39D453D16E39D453D18E3A0463E1AE29E463D1BE2A449401DE3BD554A1EE3BD554A1FE2BC554A21E3C5594D
22E3DC655724E2E0675825E3E2695A26E2E2695A28E3E774602AE3E773602BE3E877622CE2E878622DE2E674602FE2DA635531E2D65C5132E3C15048
33E3E1605535E2D9595036E2DD5A5138E3DB584F39E2D9574F3BE3F474623CE3EE6D5E3DE2D7574E3FE2E2585040E3D2524B42E2DC554E43E2AD3E3B
45E3E75C5346E2F5625847E3FD665C48E3F8645A4AE2ED6A5B4CE2EF5E554CE3C74C464EE2D6514B50E2F65F5751E3F05F5653E2F15F5654E3E55850
56E3BB434057E2A2363558E3C649445AE3FD655B5BE2F874625CE2FE75635EE2D85D515FE3DA625461E3E95D5462E2F6675B63E3EE5F5665E3EB5B53
67E2CB4F4868E3DE5C5269E2FF6D616BE2FA6B5D6CE2CE544B6EE2F061576FE3CA4C4670E2D9514B72E2E5554F73E3C1474375E3EF5B5476E2F1665A
78E3F76A5D79E2FF73637BE3FF6E607CE2F97D677DE3FB72617FE2DD665780E3DC554E82E3CC4C4683E2E0554E84E2E5605586E2E2585087E3D44E49
89E2CC4D478AE3EA58528CE2C64A458DE2B13F3C8EE297303190E387282A91E3C4484393E2FE655B94E3F2605796E2F9675B97E3EF645898E3E45E54
9AE2FF866E9CE3D568579DE2CE6A579EE2DF6F5BA0E3E36858A1E3E1715DA2E3DA6C59A4E3D3735CA5E2F79372A6E3C36C56A8E3CC6B56A9E2CA6955
ABE3BD614FACE3E87D64AEE2F48269AFE3E37C63B1E2DD7960B2E3F9866BB3E2E68266B5E2F58D6EB6E3D8705BB8E2D9775FB9E3D87F63BBE3C8755B
BCE2EC8A6CBEE3DD7E63BFE3DA735DC0E2DE8064C2E3B84641C3E3A9403BC4E2A33C38C6E26F2424C8E2692222C9E2612020CAE2612120CCE2772A29
CDE3702726CEE2702826D0E374302BD2E2742F2BD3E27C322ED4E282342FD6E3833630D7E2722F2AD8E2712F2ADAE26F2F2ADCE2863731DDE3873732
DEE3853731DFE3923B35E1E3863731E3E27D342EE4E37D342EE5E3883933E7E3873832E8E28E3D35E9E38C3C35EBE38B4238ECE3984A3EEEE3813B32
EFE3904339F1E395473CF2E38D4338F4E393473CF5E3823F34F6E39A483DF8E38F4F3FFAE37B3D32FAE37B3D32FCE3884137FEE2854337FFE3834136
00E49C453D02E49F453D03E49F463D04E4A4484006E4AE4D4307E4AA4B4208E4AC4C430AE4AE4D440BE4AD4D430DE4A74A410EE49F453D10E49C453D
11E49C453D13E49E453D14E49E453D16E49F463E17E4A0463E18E49E463D1AE4AE4D441BE4B852481DE4BD554A1EE4B9534820E4C3584C21E4DB6556
22E4E1685923E4D1605225E4E56F5D27E4E7746028E4E7766129E4E773602BE4E875612CE4E776612DE4E878622FE4E7766130E4E6746032E4D15B50
33E4C0514834E4E76C5C36E4E7625638E4E7695A39E4ED64583BE4C04C453CE4E277673DE4F46E5F3FE4E25B5240E4CB504942E4EB5D5543E4F96D5E
45E4F6746246E4EA605647E4D8554D49E4F0665A4AE4E459514BE4D8544D4DE4CF50494FE4D44F4A50E4DB514C51E4DA524C52E4E2595154E4FA6A5D
56E4C24A4457E4D5514B59E4D2534B5AE4EB60565BE4E558515DE4FF806C5EE4E76F5D60E4F1705F61E4E1675862E4E9655864E4EC5C5465E4F96058
67E4F5655A68E4F1635869E4E65C536BE4DD5B516CE4F063586EE4D5504A6FE4D9534C71E4C0464272E4D24E4973E4DC534D74E4CC4D4776E4E15C52
78E4F06A5C7AE4F76C5E7BE4EA5F557CE4F063587DE4F3665A7FE4EE645880E4F5645982E4E95E5483E4C44C4585E4D7514B86E4CC4C4787E4BB4541
89E4B8413E8AE4B3413D8BE4E758518DE4C34A448FE4AE3D3A90E4AE3C3A92E4C84D4693E4B3443F94E4B4443F95E4C94C4697E4D9544D99E4FF7564
9AE4F473619BE4FF856D9CE4DD6B599EE4C55E4F9FE4DD6D5AA1E4E7715EA2E4FB826AA3E4F8856BA5E4D6765EA6E4D87F63A8E4E18366AAE4DE7961
ABE4ED8C6DADE4F27763AEE4EB725FAFE4CC5E50B1E4CE6353B2E4EE8268B4E4D56E59B5E4CD6051B6E4D16C58B7E4E58065B9E4DD7D63BAE4DB7F63
BCE4BD6652BEE4C76955BFE4B75146C1E4AD403CC1E4AD403CC3E49C3936C5E4622020C6E4722525C7E4612120C9E46A2423CAE46B2524CCE46A2725
CDE47D322DCFE48E3C35D0E4853832D2E478312CD3E46F2E29D4E47F342FD6E47F332ED7E4813530D8E474302BDAE4712F2ADBE4712F2ADDE47A322D
DEE4873732E0E4913B35E1E4843530E2E4863731E4E46D2C28E6E4893933E7E47B332DE8E4873932EAE48B3B34EBE495433AEDE495493DEEE48A4338
EFE47F3A32F1E49D4A3FF2E493453AF3E492453AF5E48F4439F7E492463BF8E4944C3EF9E4935342FBE47A3C32FCE4884237FEE494473CFFE4893F36
00E59F453D02E59F463E03E5A4494005E6A94B4206E5AA4B4207E5AA4C4208E5AA4B420AE6AE4E440BE5BC55490CE5A4483F0EE69E453D10E59C453D
11E59E453D13E59E453D14E59D453D15E59F463E17E6A5494018E5A449401AE6BE554A1BE5BE554A1DE5BA54491EE5B852481FE5C1574C21E6CF5F52
22E5D05F5223E5E2695925E6E6715E26E5E6735F28E6E7756129E5E775612AE5E876612CE5E878632EE5E775612FE6E7746031E5EB7A6432E5E4715E
33E5D6645635E6D4665A37E5D7594F37E5D7594F39E5E767593AE6EB6C5C3CE5D8564E3DE5E85F553FE5E6635740E5E8615642E5D1524B43E5FF6B60
45E5D85B5045E5D85B5047E5EC5B5349E5DE554E4AE5F75F574BE5D5514B4DE6D6524B4EE6E95B5350E6E55D5451E6F0705F52E5ED5C5454E5F06358
55E6E96C5C57E5EB5F5558E6F56B5D5AE5E358505BE5F75F575DE6E65C535EE6EF5F5660E5E4715D61E5F2766262E6E8725F64E5E5595165E5E65B52
67E6ED5B5468E5E559516AE5F064596BE5D95C516DE6FC695D6DE5F2625870E5DA574F71E5CC4E4872E6DA544D73E6DC534D75E5CE4E4876E5F35F56
78E5DA5E527AE5E55F547AE6E966587CE5DC544D7DE6C048437FE6E2554F80E5DF534D82E5D24E4983E6B13E3C85E6C9494586E5BB454188E6AC3D3A
88E5B7443F8BE5B5433F8CE6B9433F8DE5B8443F8EE5DB504B90E5D6514B91E5CF4F4893E6DA554E94E6FF695E95E5CA574C97E6D2514A98E5D7534C
9AE6E163559BE5F26D5D9DE5BF5A4C9EE5DE6A59A0E5E87862A1E5D5705BA3E5FB9372A3E5FB9372A5E5E89370A7E5C26E57A8E5C86C57A9E5CA6E58
ABE6CD6654ACE5CC5D4FAEE6D16755AFE6D96857B1E5DE755FB2E6D36655B3E5BF6351B5E5D76D5AB6E6CF5E50B8E6E37961B9E6C66C56BBE6D7735C
BCE5C16A54BDE5C86F58BFE5BF5549C1E59B3A36C2E5822D2CC3E5782827C4E6722625C6E6762727C8E5662323C9E56A2524CAE5672523CCE57A312C
CDE6923F37CFE58B3B34D0E5963E38D1E578332DD3E578312CD4E6722F2AD6E6833530D7E677302CD9E574302BDAE576302CDCE56F2E2ADDE66E2E29
DEE57B322DDFE5873732E1E58F3A34E3E6843530E4E576302BE5E56D2C28E7E5893933E8E57A322DEAE58E3C35EBE68F3C35ECE597433AEEE593483C
EFE58E453AF1E67E3B32F3E594463BF3E594463BF5E5883F36F7E68A4036F8E58E4439FAE5905040FBE5874A3BFCE57A3C32FDE5843F35FFE594463B
00E7A0473E01E7A94B4203E6AC4C4304E7AC4C4306E6AA4B4207E7AE4D4409E7A74A410AE7A2473E0BE7A0463E0DE79E453D0FE79E453D10E79E453D
11E69E453D13E79F463E14E79F463D15E79E463D17E7AE4D4418E7B752481AE7BD554A1BE7BD554A1CE7B652471EE7D8635520E7D2605321E7E16859
22E7E56D5C23E7E6705E25E7E8796326E6E8796328E7E979632AE7E979632BE7E879632CE7E878622DE7E775602FE6E7746031E6E4725F32E6E87862
34E7E9766135E7DE6A5A36E7B7554B38E6C6504839E7B64E473AE7E787773CE6E160543EE7D0544C3FE7D9584F40E7D9574E42E7EF625743E7D5544D
44E7DA564E45E7E15A5147E7DE584F48E7BA46414AE7E157504CE7C84D464DE7D5514B4EE6E95B5350E7FF675E51E7FF726352E7E8695A54E7FE7966
56E7DA5F5257E7DC5B5159E7DE67585AE7FF7C685BE7E56B5A5DE7E26E5B5EE7DE645660E6FB7B6661E7EB756062E7EA725F63E7FE7E6865E7F56459
66E7D8524C68E7F7695C69E6E758516BE7CF5A4E6CE7FF6F616DE7E868596FE6F6635970E7ED635872E7EC595274E7E85B5375E7E2575076E7CB4D47
77E7E65E5479E7E864577BE6EE6A5B7CE7DA554D7EE7CC4D477EE7CC4D4781E7CC4C4781E7CC4C4783E6B13E3C84E781252886E779232587E77A2325
89E6BA433F8AE6C549448CE6B9433F8DE7BE45418FE7CF4D4890E7AD403C91E7C0484392E7B9444095E7C54C4696E7C24C4597E6D2514A99E7EC6458
9AE6E163559BE7D664549DE6DE705C9EE7E1745F9FE7EE8268A1E7B65849A2E7DE725DA4E7C26753A5E7DE7860A6E6F98C6FA8E7CC6E58AAE7C76050
ABE7CF5D50ADE7BF604FAEE7CA6754AFE7C05D4EB0E6CF6554B2E7B84741B4E7C6564BB5E7C25E4EB6E7C96754B8E7D16E59BAE7D3745CBAE7D3745C
BCE6D5775EBDE7DE765FBFE7A43F3AC0E7772A28C2E77F2D2BC3E6722525C5E7772828C6E6762727C8E7792E2BC9E7973D37CBE7B34D43CCE7A94940
CDE6923F37CEE78F3E36D0E7833831D1E6983F38D3E778332DD4E6722F2AD6E7732F2BD7E781342FD9E78A3833DAE7722F2ADBE7712F2ADDE776322C
DEE76F2E29E0E77E332EE1E6873832E2E7883832E4E7843530E5E7853731E7E76D2C28E8E77D342EEAE77A322DEBE7873832ECE78E3C35EEE797423A
EFE7894036F1E792483CF2E7803C33F4E79B493EF5E796463CF6E798473CF8E78A4037F9E7884338FAE7894137FCE68F4E3FFEE67E3D33FFE77B3D33
00E8A94B4201E8AE4D4403E8AD4C4305E9AB4C4305E8B4514607E8AB4C4209E8A0463E0AE89F453D0CE89D453D0DE89C453D0EE89E453D0FE89E453D
11E89D453D12E99F463D14E89E463D15E9AE4D4417E8B7524818E8BE554A1AE8BE564A1BE8B551471CE8BE564A1EE9DC655720E8E1685920E8E16859
22E9E56F5D24E8E8786225E8E7756026E8E6725F28E9E776612AE8E879632AE8E879632DE8E673602DE8E673602FE8E8796330E9E6766132E8E87661
34E8E5715E35E8E6705E36E8E2695937E9E2685939E9E574653BE8EAAB973BE8EAAB973DE8B75F553EE8D9605540E8D7574E42E8E65D5443E8EA6056
44E8EC625746E9E57D7047E8CC4F4848E8D4524B4AE8D4534B4CE8CF514A4DE8DC554E4FE8D8544D50E8BE474251E8E1574F53E8F06A5C54E9F3665A
55E8E75F5457E8ED705E58E8DF64565AE8FF77665BE8FE70615DE8DB63555EE8E0665760E8FE746361E8E96D5C62E8EF736064E8EE685B66E8DB524C
67E8C8494568E8E7575169E8FF685F6BE9E05D526CE8EC5C546EE8DB62546FE8E55F5471E8C64D4672E8DD584F73E8EC5B5375E8DD5C5276E9DE5C52
77E8DF595079E8DD59507AE8E866587CE8D9544D7EE8DD58507FE8DB554D80E8CA4D4781E8CE4D4783E8902D2E85E87F272886E872212388E8752124
89E88A2A2B8AE89F35348BE8B2433E8DE8B5453F8EE8D04E4890E8DA534C91E8C14A4493E8A8393894E8C0413F96E8BF454197E8BF484399E8D7534C
99E8D7534C9CE8CD69569DE8F27E669EE8DC7B62A0E8E48165A1E8CD765CA2E8E38166A3E8E78669A6E8E88066A7E8DD6B59A8E8D46B58A9E8E26F5C
ABE8D06E59ADE8E27D63AEE9CB6151AFE8C45A4DB1E8C14E46B2E9DB725CB4E8C86553B5E8CC6E58B6E8C66B56B8E8BF6C55B9E9C36954BBE8EE7C65
BCE8D56555BDE8BB4C44BFE87C2A29C0E86B2524C1E8772727C3E97D2B2AC5E981332FC6E87D2F2CC8E8A1443CC9E9A94940CAE8A1463DCCE8A84840
CDE8A6483FCFE8913F37D0E88B3B34D2E88B3B34D3E8933D37D4E875312CD5E8732F2AD7E8742F2BD9E8823530DAE8893832DBE8712F2ADDE875302B
DFE8702E2AE0E876312CE1E87F342FE2E97F342FE4E88A3832E5E8843530E7E876302BE8E86E2C28EAE97D342EEBE98A3933EDE88D3B35EEE8883A33
EFE8964239F0E88A4036F2E98D4539F4E8873C34F5E898473CF6E897453BF8E99A493DFAE88F463AFBE8843F35FCE89B483DFDE8934C3EFFE87D4135
00EAAA4B4202EAA94B4203EAAE4D4404E9B3504606E9B24F4507EA9F463D08E9A0463E0AE99F453D0CE99D453D0CEA9D453D0EEA9E453D10EA9F463E
11EA9F463D12EA9E463D14EAAE4E4415EAB7524817E9BE554A18EABF564B19E9BF564B1BEAD260531DE9DE67581EEAD863551FEAE46B5B21E9E6705E
22E9E56F5D23EAE7766125EAE8776227EAE7766128EAE8786229E9E979632BEAE775612CEAE6735F2DEAE878622FEAE7786230E9E6766132EAE67560
33EAE76F5E35EADC665736EAE1685937E9E2685939EAE370603BEAE697843CE9EEB09B3DEAE19F8D3FE9CC534B40E9D5584E42EAC44F4743EAC84F48
44E9F1695C45E9F16D5F47E9BB4C4649E99634334AEAB6433F4BE9DF58504DE9C249444EE9D3524B50EAE15B5351EACA4D4753EAC84C4654E9F3665A
56E9F0625857E9FF887059EADB68575AE9E065575CE9E564575CE9E564575EEAFD7B6760E9EC705E61EAEB6D5C62EAEC6B5B64EAE86A5A65EAEF6B5C
67EAD4534B68E9CC4B4669EAD8524C6BEAEB5D546DE9F6675B6EE9EB61566FE9E95E5470E9D5554D72E9D8584F74EAE96D5C75EAD25E5176EAE56E5C
78EADF595079E9F26A5C7BE9DD62557CE9F371607DEAE261557FEADE554E80EABB464182E9902C2D83EA98343285EA952E2F86EA88292B87EA7D2527
89EA7E26288AE98E2B2D8CEA7C24268DEA7F26288EEAC6494490EAB4443F91EA9B383593EAA53C3894E9AD3A3996EAB6454097EAB5443F98EAD8514B
9AE9E15C529BEAFD7A669DE9E4705D9EEAD06956A0EAFF8B72A1EAEC7661A2EAF57F67A4EAE57761A6EAE87661A7EAED7963A8EAFC7764A9EACD554C
ABEAD26153ACE9DF715DAEEABA5649AFE9CC5B4EB0E9CE544BB2EAC6735AB3EAD17D61B5EAD4775EB6EAD1715BB8E9D27A5FB9E9C36954BAEAB94B43
BCE99F3A37BEEA6F2525BFEA672423C0EA702726C1EA6C2625C3E97D2B2AC4EAA8433DC6EAAD4D43C8EA924138C9EA9B433BCAEAAB4A41CCEAA74940
CEEAA3473ECEEAA3473ED0EA944038D1EA8E3D36D3EA8C3C35D4E9853832D6EA74302BD8E977302CD9EA7D332EDAEA742F2BDCEA853631DDEA722F2A
DEE974302BE0E9712F2AE1E977322DE3EA7F342FE4EA823530E5E9883732E7E9853631E9E96E2C28EAE97D342EEBEA7D342EEDEA7A332DEEE98C3B34
EFEA8A3A33F0EA873A33F2E98D4539F4E9823D34F5EA813D34F6EA853C33F8EAA04A3FF9EA96473CFAEA8F4439FCEA8F4339FEEA8F4439FFEA994E40
00EBAA4B4201EBAB4C4303EBAD4D4305EBA74A4105EBA74A4107EB9F453D09EB9B453C0AEB9E453D0CEB9E453D0DEB9F463D0EEB9D453D0FEBA0463E
11EB9E463D13EBAE4E4414EBB7524815EBBE554A17EBBF564B18EBB450461AEBD05F521BEBDE66571DEBD461531EEBE46A5B1FEBE56F5D21EBE77460
22EBE7766123EBE7736025EBE8766127EBE8796328EBE87A632AEBE674602AEBE674602CEBE777622EEBE877622FEBE8796330EBE6756131EBE87661
33EBE6705E34EBE1685936EBDF675837EBDF675839EBE2695A3AEBE3695A3BEBE27E6D3DEBF8B59E3FEBF3B09B40EBEEA89442EBDF675C43EBC45048
44EBC54E4746EBF56D6147EBF2A99548EBFFC1AB4AEBE9A4924BEBDE82754DEBE359514EEBEB5D5450EBED625751EBD6564D53EBE4595154EBDC564E
55EBD7534C57EBF3665A58EBF7706059EBEC75615BEBF472615CEBEB77615EEBEF715F60EBF76F5F61EBEB6A5B63EBEB695A64EBDD605465EBED6559
66EBFA736268EBE65B526AEBC949456BEBCD4E486CEBE95A526EEBE556506FEBE2564F70EBFF685E72EBF7615873EBE2575074EBFF726277EBDE6456
78EBEF615779EBF96F607AEBC95A4D7CEBD1564D7DEBCF534B7FEBD2514A80EBD7544C82EBB8444083EBC4494484EBA33C3885EBAD3B3A88EB812829
89EB7622258AEB7123248CEB7A24268DEB7925268EEBAD3D3B90EBB5423E91EBA33B3892EBA83E3A94EBBB464195EBDE584F97EBDC5A5098EBE45E53
9AEBE961569BEBE562569CEBC2584C9EEBD76354A0EBDD6A59A1EBF97060A3EBBA5C4CA4EBD56354A5EBDE5A51A7EBD0534BA8EBBF4E46AAEBCC6252
ABEBDF735EACEBC46251AEEBB4614EAFEBB36751B1EBA9634DB3EBC36D56B4EBB96953B5EBAE664FB7EBC87059B8EBB8584AB9EBD2574DBBEB8B3230
BCEB85312EBDEB893430BFEB622322C0EB6A2625C2EB8B3330C4EBB45749C4EBB45749C6EBA94D42C8EB9D473DC9EB934138CAEB9B433BCBEBAF4C42
CDEBA3473ECFEBAA4940D0EBAB4B41D1EB8E3E36D3EB833831D4EB8C3C35D6EB77332DD7EB78312CD8EB76302BDAEB833530DBEB712E2ADDEB833530
DEEB732F2BE0EB722F2AE1EB7A332DE2EB73302BE4EB7F342FE5EB80352FE7EB853631E9EB843631EAEB76302BEBEB6E2C28EDEB8A3933EEEB7A332D
EFEB863832F1EB883A33F2EB944038F4EB8B4438F5EB9C4D40F6EB813D34F8EB8F4339FAEB92453AFBEB93463BFCEB883F36FDEB8B4137FFEB8F453A
00EDAE4D4402EDAC4C4303ECBA544904ED9F463D06EC9F463D07ED9C453D09EC9F453D0AEC9D453D0BED9F463D0CED9E463D0EED9F463D0FEC9F463D
11EDAE4E4412ECAE4E4414EDBD554A15EDBF564B17EDBE564A18ECBE564A19EDDD66571BEDD260531DEDE56F5D1EECE56F5D1FEDE6735F21EDE77360
22EDE7756024ECE8776225ECE7756126EDE8796328ECE8786229ECE775602AEDE875612CEDE5725F2EECEA79632FEDE8766131EDE7705E32EDE16C5B
33EDDC665735ECE2685936ECE1685937EDE1695939EDDF68593AECE46A5B3CEDD968593DECEBA28D3FECEEA89440ECC2695E42ECF7B29D43EDF2B09B
45ECD95D5446ECD7574F47ECF1645949EDE670634AEDDF80724BECEEB39F4DEDEFB09D4FECF2665B50EDFA746551EDE6625653ECD2544C54ECC44C46
55ECDA554E57ECEC5D5458ECF1665A5AECF2715F5BECFF846C5CECEF6E5D5EEDF475625FECF6746261ECD75B5062ECD85F5263ECD7584F65ECDC574F
66EDD8564D68ECEE5F5669EDDD574F6BECA73C396CECBD46426EEDE95B536FEDE2585071ECDE584F72ECE6595174ECF7615875ECE45E5476ECDC5950
78ECE7665879EDEB6C5C7BEDDF5E537CEDEE695B7DEDE25C527FECE0585080ECEE5C5482EDD1544C83EDE9595284EDC4494486EDD8524C88EDBC4641
89EDAA3C3A8AED9B34338BED9B32328DEDA436368EEC94313090EC872B2C91EC8E2F2F93EDB8443F94EDC84D4796ECCB554B97ECD95E5298EDF16B5C
9AEDAC443E9BECE05B519CECFE6E609EECE164569FECE66D5CA1EDD85D51A3ECB34B42A4EDCB6051A6ECCC584DA7ECCE6051A8ECD56B58A9ECE67761
ABEDD06856ADECDD8265AEECDE8466B0EDF28C6EB1ECCD765CB2EDD3795FB4EDD26856B5EDC7534AB7ED943934B8ED8F3431B9ED7C2C2BBAED943633
BCEDA03F3ABDEDA6413CBFED933B35C0EDBD5348C2ECA54E42C3ECBB5B4CC5ECB55749C6ED9C4A3FC7ECBE564AC9EDA04A3FCBECA7493FCCECA84940
CDECA3483FCFEDAD4B41D0EDA2463DD1EDAA4A41D3ED8E3D36D4EC833832D6ED8B3B34D7EC78332DD8ED76312CDAEC722F2ADBEC833530DDEC823530
DFEC74302BE0EC74302BE1EC712F2AE2EC79322DE4EC75312CE5EC7F342FE7EC8D3A34E8ED8E3A34EAED833530EBEC76302BEDEC7D342EEEEC8A3933
F0ED7B332EF1ED863832F2ED883832F4EC904239F5EC8A4338F6ED8A4338F8ED854136F9ED7F3A32FBEC94453BFCEC96473CFEED893F36FFEC844136
00EEAC4C4301EEA84A4103EEA0463E04EE9E453D06EE9C453D07ED9C453D09EE9E453D0AEE9F463D0CEEA0463E0DEE9F463D0EEE9E463D10EEAE4E44
11EEB7524813EEBC554A14EEBF564B15EEB5514717EECF5F5218EEDD66571AEED360531BEEE2695A1CEEE56F5D1EEEE6725F1FEEE8796321EEE67360
22EEE9796323EEE7746025EEE9796327EEE8766128EEE675602AEEEA79632BEEE5725F2CEEE777622DEEE978622FEEE7756131EEE46F5D32EEE06859
33EEE2685934EEDE665836EEE0675838EEE1685939EEDE6A5B3BEED261543CEEE26D5E3EEEE36E5F3FEEE2746440EEEF9B8642EECE594E43EEC1584F
45EEE1A28F46EECD857647EEBB524A49EEE075694AEEE983754BEEDA8C7D4DEEC35B534FEEFAB6A24FEEFAB6A252EECD504952EECD504954EEE47065
56EEDF5B5356EEDF5B5359EEF162585AEEE667595BEEFF886F5CEEE978625EEEE26A5960EEFF846E61EEEB6D5C63EEDE685863EEDE685865EEDD6456
66EEE2615568EEDB554E6AEEE362556BEEC44D466CEEC54A456DEEB945406FEEF9635970EEEB5B5372EEB9474174EEF5766374EEF5766376EED86757
78EEEC766179EEFC826A7BEEDB62547CEEDE5C527EEEE364577FEEEA655880EEEE5F5681EED3544C83EEBE474284EEBC464186EEE4575088EDBC4641
89EDAA3C3A8AEE9733328CEE9632318DEEB13C3B8FEEAC403C90EEC44A4591EE98373492EEBA444094EEB3453F95EEC0494397EEE55A5298EEEC6156
9AEEC44D469BEEAB423D9CEEB745409EEEC54D46A0EEFF7967A1EECE5B4FA2EEE2715DA4EEAF5547A5EDE36D5BA6EED86957A8EED86958AAEEE36A5A
ABEEDD5D52ADEED45E51AEEEDD6F5BAFEEEA7E65B1EEE6705DB2EECC5F51B3EEC65249B5EEAD433DB6EE8D3531B8EE953935B9EE7D2D2BBBEE9D403A
BCEEAA473FBDEEA4463EBFEEBE6250C0EEBD6351C2EEC26552C3EEA15545C4EEC26050C6EEAE5447C8EEAC4E43C9EE9C473DCAEE9D473DCBEE924138
CDEEAC4B41CEEEA3473ED0EEB34D43D1EEA4473ED3EE954039D5ED873A33D6EE8A3B34D7EE913D36D9EE73302BDAEE75302BDCEE732F2BDDEE7F342F
DFEE8A3833E0EE76312CE1EE732F2BE2EE76302CE4ED712F2AE6EE76312CE7EE80342FE8EE7D342EEAEE823530EBEE833530ECEE833630EEEE6E2C28
EFEE7D342EF1EE7B332EF2EE863832F3EE883832F5EE933F37F6EE914339F8EE984A3EFAEE7E3A31FBEE8D4138FCEE9B4A3EFEEE98473CFFEE8A4036
00F0A0463E01EFA0463E03EF9D453D05F09E453D06EF9E453D07EF9E453D08F09E453D0AEF9F463E0BEFA0463E0DEF9E463D0EF0AF4E440FEFAE4E44
11EFBD554A13F0B6524714EFB5514715EFBB544917EFDC655718EFE068591AEFE2695A1BEFE56F5D1CF0E56F5D1EF0E7756120EFE6725F21EFE87862
22F0E7766124EFE8786225EFE97A6326EFE7756128F0E676612AF0E6735F2BF0EA79632CF0E876612EEFE775612FEFE4705D30EFE6705E32EFE26859
33EFE1685934EFE1675936EFE3695A38F0E16E5E39F0DD6C5D3AEFD764563CEFE971613DEFE878683FF0DF716140EFE8877542F0F8B29A43EFEFA08B
44EFE46E6046F0D97C6E47EFC1736749F0973A364AEFD35B524CEFFBB09C4DEFF1A9964EEFF1A99650EFE4A59351EFF1998953EFD76D6254EFC6544D
55F0C4514957EFF4A29158EFF4A89659EFF0695F5BEFE561565CF0FB665C5EF0E261555FEFF3736461EFEA675963EFEC675964EFE76B5B65EFE66357
66F0E6625668EFD2554C6AF0F8695C6BEFEB5B536CEFFD635A6EF0E358516FEFF0635871F0EF5E5572EFEA5B5373EFE35A5174F0D5524B76F0D7544C
77F0F8685C79EFF26E5E7BEFE177607CEFDE69597DEFDB60537FEFE75F5581EFE0615581EFE0615583EFBB484285F0C1494386F0C64A4587EFD8534C
89F0DF564F8AF0CB4D478CEFBC45418DEFBD45418EEFBB454190F0A5393791F092323193F076252694F080282995EFD04F4997F093323198EFDD544D
9AF0E259519CEFB849429DEFB849429EF0E868599FF0DD6E5BA1EFDF6D5BA3F0F1876BA4EFBB6250A6F0D7725CA7EFC56352A8EFAD5547AAEFC35E4F
ABEFC65D4FACEFC75B4EAEF0C55C4EAFEFC8564BB1EFC75048B2EFCB524AB4EFA7413CB5F0953B35B7F0B24C43B8EF8A3631B9EF82332FBBEFB24F45
BCF0B2604DBDEFB1604DBFEFC86855C1EFBE6250C2F0CD6A56C3EFC06652C4EFA75646C6EFB7594AC7F0B05547C9F0A34C41CBEF95433ACCF0944239
CDEFA2473ECEEFAD4B41D0F0A64A40D2F0A4463ED2EFA94940D4EF8D3D36D6EF843831D7EF8C3C35D9EF7A342EDAEF73302BDBEF78312CDDEF76302B
DEEF7C332EDFEF823530E1EF722F2AE3EF76312CE4F076312CE5F074312CE7F06F2F2AE9EF7D342EEAF07D342EEBEF81342FECEF833530EEEF76302B
EFF076302BF1F07D342EF2EF7B332EF3EF863832F5EF853932F7F0913F37F8EF8A4238F9F08A4237FAEF8E453AFCEF893E36FDEF9B4A3EFFEF99483D
00F19E453D01F19F453D03F19C453D05F19F453D06F19E453D07F19D453D08F19E463D0AF19F463D0CF09E463D0DF1AF4E440EF0AF4E4410F1BC554A
12F1B7524713F1B9534914F1D3605315F1DB655616F1E0675918F1E168591AF0E56E5C1BF0E6705E1CF1E877621EF1E7735F1FF1E8776221F1E77661
22F1E87A6324F0E87A6425F1E7756027F1E8766128F0E6766129F1E6735F2BF1E878622CF1E876612EF1E76F5E2FF1E46E5D30F1DF675832F0E16859
33F1DF675835F1E2695A36F1DF675838F1DA6D5E39F1D362543BF1E777663CF1E473633DF1E26E5E3EF1E06E5F40F1F2A99241F1F5AF9743F0EDA892
44F1EEA99246F1E9A99447F1FBB8A148F1F3A8944AF19C3E3A4BF1973D394DF0E47A6C4FF1F4B19D50F1E4958451F1C14E4753F1DF746854F0D0655A
56F1E8847457F1EDA29058F1FCBCA75AF1FFC0AB5BF0EE60565DF1E85E545EF1D7554D5FF1DB574F61F1F4635962F1E15C5264F1E15C5265F1DA5D52
67F0E6655868F1D3524B6AF1DD5E536BF0E159516DF1C64C466EF1C64D466FF1DB564E70F1F2615772F1E1574F73F0E4595175F0D3524B76F1CF5049
77F1E75C5379F1C54D467BF1ED5D557CF1D2564D7DF1CF5C4F7EF1DD5F5380F1D3534B82F0CC4F4883F1C94C4685F1D3514A86F0C64A4588F1E25750
88F1E257508AF0CB4D478BF1ED5D548DF1B9433F8EF0BE4A4390F19F383692F18B302E93F076252694F1A43B3896F198373497F1AF423D98F1C54E47
9AF0E259519BF1E45C529DF1D95E529EF1E06054A0F1EB7963A1F1EC7C64A3F0F1876BA4F1E27861A5F1EE8368A7F1C36854A8F1CF6A57AAF0CD6C57
ABF1C5594CADF1D25B4FAEF1DA6154AFF1C04F46B0F1A8433DB2F1AB453EB3F1A7463EB5F1CB5A4EB6F1B05145B8F1B35146B9F1C86D57BBF1B46C54
BCF0B2604DBDF1AE5F4CBFF1C26D57C0F1C56653C1F1B55D4CC3F1BE6351C4F1C16552C6F1C05E4EC7F1AC5446C9F1A14E41CBF19C473DCCF0944239
CDF1924038CEF0A84940D0F0A64A40D2F1B14C43D2F0A4463ED4F1AA4A41D5F0913F37D7F18B3B34D9F1893A34DAF1993F38DCF176302CDDF1742F2B
DFF1823530E0F1722F2AE1F0893832E2F1873732E4F076312CE5F176302CE7F16F2E29E9F0833530EAF1843631EBF0903B35EDF17F332FEEF1833530
EFF1823630F1F16E2C28F2F17D342EF4F17B332EF5F1863832F6F1893933F8F093433AF9F08A4237FBF192483CFCF191473BFDF1813C33FFF193453A
00F29F453D01F29D453D03F29E453D04F39E453D06F29D453D07F29F463E08F2A0463E0AF29E463D0CF2AF4E440DF2B752480EF2BC554910F2BF564A
11F3B9534812F2B9534814F2DC655715F3CF5F5116F2CF5F5118F2E46C5C19F2E6705E1BF2E775611CF3E773601EF2E776611FF2E8766121F2E87A63
22F2E8796323F3E8766125F2E5746027F2E9796328F2E5725F29F3E879632BF2E775612CF2E976612EF2E6705E2FF2E3695A31F3E0675832F2E16759
34F2E3695A35F2E1685936F2E2685A38F2D5655739F2D8695A3BF2E274643CF2E06B5B3DF2DF6E5E3FF2EC988340F3F4AE9642F2ECA79143F2EAA68F
44F2EDA89246F2E4A38E47F2E5A48F49F2EAAB964AF2DA97854CF2A548424DF2C77D704EF2E4AC9850F2E0A89551F2DB9D8C53F2BE5B5354F2AB4C47
55F2E6A08E57F2F7B9A459F2FFC1AA5AF3FCBDA85BF2F3B6A25DF2E98F805EF2E0615860F2DE574F61F3C7675E62F2D9564E64F2F05F5665F2DF5950
66F2BB464168F2DC575069F2E25E566AF2E971636CF2CC51496DF3D85D556FF2C3504770F2E4595172F2DE585074F2DB554E75F2D4524B76F2EF5D55
78F2CB524979F2D0514A7BF3D9584F7CF2CD534A7DF2E882757FF2E4A69481F2E3615682F2EF5E5583F3E25C5284F2E0574F86F2D7554D88F2D6554D
88F2D6554D8BF2D1564D8CF2DF5F538DF3E65C538EF2BD4A4390F29B373591F294343292F2A23B3795F2DA574E95F2DA574E97F2E0585099F2E15A51
9AF2C14E469BF2DD62559DF2ED7E669EF2EA7B649FF2FF826AA1F2E5745FA2F2C86050A4F3F38068A5F2BA5F4EA7F2D3785EA8F2D9765FAAF2C45F4F
ABF2CC6654ACF2B55347AEF2BE4E46AFF2BA4E45B1F3C35B4DB2F2C2584BB4F3B45447B5F2BF5549B6F2BD5A4CB8F2CA765CB9F3C07158BBF3B66952
BCF2A8644EBDF2AE5F4CBFF2BE6E57C1F2CF6E59C1F2CF6E59C3F2CA6956C5F2BD6551C6F3A55747C7F2C26050C8F2B6584ACBF2BF574ACCF2A0493F
CDF296433ACEF297423AD0F2B04C43D1F2A2473ED3F2B34D44D4F2A5473FD5F2AE4C42D7F28F3D36D9F2893A33DAF28C3B35DBF3933D37DDF2732F2A
DEF2722F2AE0F3732F2BE1F2712E2AE3F2853631E4F2712F2AE5F3722F2AE7F278322DE8F26F2E29E9F270302AEBF2853731EDF2913C35EEF27E332E
EFF2833530F1F277302CF3F27D342EF4F2893933F5F27B332EF7F28A3933F8F38A3A33F9F28E3D36FBF2894037FCF291473BFEF2823D34FFF2863C34
00F39C453C02F49E453D03F49D453D05F4A0463E06F3A0463E07F3A0463E08F39F463E0AF4AF4E440CF3B752480DF4BC55490EF3BC554A10F3B85248
11F4CE5E5113F3DC655714F4D2605316F3E1675917F4E56F5D18F4E6715E19F4E774601BF4E773601DF4E979631EF4E7746020F4E9796321F3E87963
22F3E7786224F4E8746025F4E7776126F3E8786228F3E8776229F4E876612BF4E4735F2CF4E7705E2EF4DC66572FF4E2685930F4DD665732F4DF6758
33F4E36A5A35F4E0695A36F3E36E5F38F3D2615439F3E26D5D3AF4E879683CF4DD6C5C3EF3EC99843FF3F4AD9540F4F5AF9741F4EBA79043F4EDA992
44F4F2AD9646F4E4A48E47F4E4A38E49F3EEAA934AF4E0A08B4BF3DEA28E4DF3E3A28F4FF4DEA49050F4DDA49051F4DDA59153F4DBA59254F4E1A694
55F3E2948457F4E6998958F3F3B5A05AF4FFBFA95BF4FDBDA75DF4E4AD9A5EF4E2AA975FF3F7AF9D61F4F5B9A562F3A5534D64F39E3E3C65F48D3432
66F49E3C3B68F3BE7B706AF3E1AD9B6BF4CE9F8E6CF4DFAC9A6EF3D0524B6FF4E9817471F4E35B5272F4E6615673F4E25C5275F3D3574D76F4D6564D
78F3EC625779F4E76A5A7AF4E96E5D7CF3DA554E7DF3D3574F7FF4D65E5280F3E58C7B82F3E6655883F3E25C5284F4CB504986F3D3554C88F3E46155
89F4E3745F8AF3E866588CF4DE67588DF4DE66578EF4E06B5A90F4D75E5292F3CE554C93F3C54D4694F3BF4A4495F4D9574E97F4DB5C5198F3C54E47
9AF3D3594F9BF4CD5B4F9DF4D861539EF4EA6F5DA0F3ED7D65A1F4DC6F5BA3F4BD5348A3F4BD5348A6F4C7544AA7F4CA574CA8F3EB7561AAF4B35045
ABF4C6564BADF4B95B4CAEF4B5584AAFF3C56050B1F4C75D4FB2F4CD5E50B3F3BD5449B5F4BF6853B6F4B8624FB8F4CE785EB9F4CC785EBBF4C36E57
BCF4AF6851BDF3A65D4ABFF4B66350C1F3C36653C1F4C06853C3F4BE6150C4F4C06452C6F4C06552C8F4BF5E4EC9F3AC5346CAF4B45648CCF4AC4E43
CDF49C473DCFF4914038D0F3A94940D2F4A4473ED3F3A4473ED4F4AB4A41D6F4A84940D8F4913F37D9F48B3B34DAF4833831DCF4983F38DDF374302B
DEF4722F2AE0F46F2E29E1F4732F2BE2F3732F2BE4F4863631E6F4732F2BE7F374302BE8F4722F2BEAF372302BEBF473312BECF47C332EEEF3923C36
F0F47D332EF1F4843530F2F377302CF4F37D342EF5F47D342EF6F37B332EF8F38A3A33FAF38D3C35FBF48B3C34FCF3894036FDF4894036FFF3823D34
00F59E453D02F59D453D03F59D453D05F5A0463E06F59F463E07F59E463D08F5A74A410AF5B752480BF5BB54490DF5BF564B0EF5B8534810F5CB5C50
11F5DB645613F5D7635514F5DD665715F5E46B5B17F5E6725F18F5E673601AF5E774601BF5E6735F1CF5E879631EF5E776611FF5E8786221F5E77561
22F5E6756023F5E8746125F5E8796326F5E6735F28F5E8786229F5E876612BF5E6705E2CF5E46F5D2DF5E168592FF5E1675931F5DB655732F5E2695A
33F5E2685935F5DC6C5D36F5D8685A37F5D9675839F5DE6F5F3BF5E06F5F3CF5E171613DF5ED9C863FF5F3AE9640F5F0AB9442F5EFAA9343F5ECA891
44F5E9A79146F5E2A28D47F5EBA89149F5DF9F8A4AF5E3A38E4BF5E8A6904DF5E9A8924EF5E7A69150F5DFA59151F5DDA49053F5E5AC9854F5D19786
56F5AF554D57F5D2897B58F5EBA5925AF5F29C8A5BF5EFAA965DF5E081735EF5F3B19D60F5E4AB9860F5E4AB9862F5E7B09D63F5EBB29F66F5C78A7C
67F5B1635A68F5BD877969F5EBB3A06BF5FFC4AE6CF5E8B09D6DF5DEA8966FF5AD4E4971F5DA544D72F5DB574F74F5E9695A75F5D6605376F5D85C51
78F5DD595079F5F2665A7BF5E468597CF5EF7C687EF5F78E7D7FF5FF948280F5F0625881F5DB5C5183F5C64F4785F5CB524A86F5D9584F88F5C85048
88F5C850488BF5FF836C8BF5FF836C8DF5DB6D5A8EF5DA655690F5C5564B91F5D75B5093F5CC5B4E94F5D3574D96F5CF544B97F5EF625898F5D6584E
9AF5CE564C9BF5E468599CF5B951469EF5E76E5CA0F5C9544BA1F5BB4D45A2F5CF544CA4F5C25047A6F5CF6152A6F5CF6152A8F5CB594DAAF5C55C4E
ABF5ED7762ACF5BC5D4DAEF5C3574BAFF5C96051B0F5C76252B2F5BE6150B4F5C36251B5F5BF6854B6F5C86C57B8F5C8715AB9F5C27259BAF5C07158
BCF5B76953BDF5B66D55BFF5B1614EC1F5BB6C55C2F5C56955C3F5BF6250C4F5BE6351C6F5BA6350C8F5C06251C9F5BD5D4ECAF5B7584ACCF5B35447
CDF5BF574ACEF5A0493FD0F597423AD2F5AE4B42D3F5A3473ED5F5B34D43D6F5A2463DD7F5AB4A41D9F58E3D36DAF58B3B34DBF5833831DDF5993F39
DEF577332DE0F579312CE1F56F2E29E3F57D332EE4F57F332FE5F58A3832E6F57B322DE8F574302BE9F5712F2AEBF5712F2AEDF57D332EEEF5873732
EFF5823530F1F57D332EF2F5843530F3F5813530F5F56E2C28F7F5883832F8F57B342EF9F5853731FAF5893933FCF58A3B34FDF598433AFFF58C4539
00F79D453D01F69D453D03F79F463E04F6A0463E06F7A74A4107F7AF4E4409F7BB54490AF7BB55490CF6BF564A0DF7B953480EF6B953480FF6C75B4E
11F6E3695A12F6DB655614F7E56F5D16F6E6725F17F7E8796318F7E774601AF7E878621BF6E878621DF7E87A631EF7E87A631FF7E8786221F7E67460
22F6E7746024F6E8796325F6E5725F26F7E8796328F7E7766129F6E976612AF7E56F5D2CF6E36B5B2DF7E168592FF6E1675930F6DB655731F6E26959
33F7E36A5B35F7D7645636F7D6695A38F7E1746439F6E473633BF7DF71613CF7ED9A853DF6EB9C863FF7EFAA9340F7ECA89142F7EDA89143F6F2AD96
44F6E4A38E46F7ECA89247F6F1AB9549F6E1A18C4AF7EBA8924CF7EEAC954DF7E6A58F4EF7E4A38E50F6E5A58F51F6DDA28D53F6D9A08D54F7DBA08C
55F6DFA79357F7D8A08D58F6DDA6925AF7E2A9965BF7DDA5915DF6F0AC985EF7F4B5A05FF6F3A99561F7E3A28F62F6F4B29E64F6F3B8A466F6F2B8A4
66F6F2B8A468F6D8A4926AF7E2AC996BF6EAB19D6CF7F0B5A16DF7EAB09C6FF6E88F7F70F6E88A7972F6E4665973F6EE635874F7E0978776F6DB9483
77F6F3AA9879F7FFC4AE7AF6E39C8B7CF6E1655B7EF6D65E547FF6EE695B80F6F76E5F82F6EB675A83F6D3554C85F6DE5D5286F6D5544C87F6E05A51
89F6C04E468AF6D4554D8BF7F5AE998DF6E66D5C8FF6D76D5A90F7F1AD9891F6C8695A92F7DB665895F6CC574D96F6C4574B97F6E36A5A99F7CD534B
9AF7BC4C459BF7D55A509DF6BF4D459EF6CF534BA0F7CD584DA1F6BC4E46A2F6D95B51A4F7D16353A5F7D06152A6F7BF5248A8F7CE6655A9F6CC6353
ABF7D7725CADF7CD775DAEF6C16452AFF6BF6C55B1F6C26955B2F6CC6A56B4F7B05749B5F6BD6753B6F6C06854B8F6CB6F59B9F6CE795EBAF6CC785E
BCF6C46E57BEF6AC6750BFF7A15B48C0F6B2614EC2F7BA6B54C3F7C46955C4F7CA6956C6F7CC6A57C8F69A5042C9F7AF5A4ACAF7C26050CCF7B45648
CEF7AD4E43CEF6AA4D42D0F79E483ED2F6A94940D3F7AA4A41D4F7A2463ED6F6B34D43D7F7A8483FD8F7A84940DAF78D3D36DCF7873933DCF6873933
DEF6993F38E0F776322CE1F7732F2BE3F76E2E29E4F780342FE6F68A3833E7F78A3832E8F674302BE9F7722F2AEBF7702F2AEDF677322CEEF777322C
F0F6833630F1F6933C36F2F67D332EF4F6813530F5F780352FF6F66E2C28F8F6883832FAF6853731FAF77B342EFCF7883933FEF7883A33FFF7964239
00F89D453D01F89F463E03F89F463E04F89E463D05F8A74A4107F8B7524808F8BB54490AF8BD554A0BF8B853480DF8C2584C0EF8D9635510F7E16859
11F8D1605213F8E56F5D14F8E6705E15F8E56F5D17F8E7756118F7E774601AF8E876611BF8E775611DF8E879631EF8E7786220F8E7756120F8E77561
22F8E7776224F8E7746025F8EA796326F8E8766128F8E5746029F8E76F5E2BF8E068592CF8E168592DF8E167592FF8DB655730F8E2695A32F8DF6758
33F8DE6D5D35F8D6635536F8E26C5D38F8E36F6039F8DF6D5D3AF8E26F603CF8EEA38C3DF8F5AF973EF8F2AD9640F7ECA89141F8EDA89243F8E3A38D
44F8E3A38E46F8F1AC9547F8EAA69048F8E3A28C4AF8E9A7914CF8E4A38E4DF8E7A6904FF8E9A89250F8DC9D8851F8EDAA9453F8E5A48F54F8D29682
56F8CD887757F8DC9D8958F8E4A9955AF8DBA28F5BF8DDA5925DF8E6AC985EF8DFA7945FF8E9AF9B61F8E5AB9862F8DBA59264F8E2AA9765F8E9AF9C
67F7E5AC9968F8DA9F8D6AF8E0AA976BF8DDA8966CF7F0B5A16DF8EBB29E6FF8ECB09D71F8ECB09C72F8E7AD9973F8F3B7A275F8E2A99677F8F79F8D
78F8DE625879F8E163597BF8D688797CF8F2B19D7EF8FCBCA67EF8FCBCA680F8EBB09C81F8F1B6A183F7E2807185F8E8A39086F8E66A5F87F8D2554D
89F8E996858AF8FFBAA68CF8E1A9968DF8F2B6A18EF8D89D8B90F8DE817391F8DE625593F8C7504894F8C24F4796F8E5807297F7E0685A98F8D15B51
9AF8CF59509CF8DE64589CF8DE64589EF8D76153A0F8BF574CA1F8B65349A2F8DA7461A4F8D56354A5F8C15C4EA7F8D28F7CA8F8DC9883AAF8DC7961
ABF8DD8064ACF8CA775DAEF8D48365AFF8C07158B0F8BE6C55B2F8C46754B4F8AA5446B5F8B4594AB7F8C16854B7F8C16854BAF8CE795FBBF8CD785E
BCF8B76A53BEF8AE6750BFF8AE6851C0F7B2624EC1F8AF604DC3F8C36C56C4F8C66654C6F8C06452C8F8C16552C9F8A95948CAF8C76553CBF8B85B4C
CDF8A64F43CEF8B15346D0F8A0493FD1F897443BD3F89B433BD5F8A3473ED6F8A84940D7F8AE4B42D9F8A94940DAF8A7483FDBF78D3C35DDF8843831
DFF8943E37E0F8863932E1F875312CE3F8722F2AE4F8722F2AE5F8833530E7F880342FE8F7722F2AEAF8712F2AEBF876312CECF779322DEEF872302A
EFF877312CF1F8853731F2F8853731F3F8933C36F5F8853631F7F877302CF8F86E2C28F9F87D342EFBF87C342EFCF8843731FEF88C3B34FFF7964239
00F99F463E01F99F463E03FAA74A4104F9A74A4106F9B7524807F9BA544909FAB853480AFAB953480CF9C1574C0DF9D763550EF9DD665710F9D26052
11F9E36A5A13F9E6705E14F9E56F5D15F9E8776216F9E7766118FAE979631AF9E775611BF9E978631CF9E979631EF9E775611FF9E7756021F9E77661
22F9E8786224F9E7776225F9E9786227F9E7756128FAE46F5D29F9E7705E2BFAE168592DFADF67582DFADF67582FFAE66B5B30FADB665732F9DE6A5B
33FAD5655735FAE36C5D36F9E8736238F9E36C5C39FAE271613BF9ED99843CF9F5AF973DF9F8B2993FF9EBA79040FAEDA89242F9E9A79143F9E1A18C
45F9EDA99246F9F3AD9648F9E3A38D48F9E3A38D4AF9EBA9924CF9E6A58F4DF9E2A28C4EF9DD9E8950FAE8A79151FAE1A18C53F9E5A58F54FADB9E89
55F9E0A28D57FADD9F8A58FAD397835AF9D99E8A5BF9DAA08D5DFADB9E8A5EF9DBA28E5FF9D3948361F9EBB19C62FADDA49063F9E0A89566F9DFA795
66FADDA59268F9E0AA9769FAD4A08E6AF9DEA8956CF9D4A08F6EFAE7AE9B70F9E5AD9A70F9E5AD9A72F9E9AD9973FAE3AA9675F9F7BAA476FAF1B4A0
78F9F2AF9B79F9DA89797BFAF6B5A17CF9FFBEA77DF9FBB39D7FF9E2A99580F9E3AA9682FAE5A79383FAD97F6F84F9D0948386F9DA877787F9F29483
89F9EF97858AF9FBB19D8CF9D57D6F8DF9D661578EF9E15D5390FAC9675B91F9CB564C93F9D3918095F9DF8F7F95F9DF8F7F97F9B55A5099FAD39381
9AF9DF9A889BFAD7695C9CF9DB9B889EF9C97B6CA0F9C36857A1F9B97563A3F9D17D6AA4F9CC7161A5F9C06558A6F9C66756A8F9CD7A5FA9F9BF6D56
ABFAD7765EACF9CA785DAEFACC755CAFFAD18163B0F9BE6C55B2FAB86852B3F9C26552B5F9B2594AB7F9BF6853B7F9BF6853B9FAB35F4DBBF9C07058
BCF9BF7158BDF9B86852BFFAAF6750C0FAAF6952C2F9B86551C3F9BB6C55C4F9BE6753C6FAB85F4EC8FACA6855C9F9C06552CBF9C15E4ECCF9AA5345
CDF9AF5447CFF9A54C41D0F9A94C42D2F996433AD3F997423AD4F9A5483FD5F9AF4C42D7F9A4473ED9F9A2463DDAFAA84940DBF9A3473EDDF98B3B34
DFFA843832E0F9993F39E1FA993F39E2F9722F2BE4F9712F2AE6F9843530E7F9712E2AE8F97F332EEAFA843630EBF9712F2AECF976312CEEF975312C
EFFA73302BF1FA75312CF2FA7F342FF4F9933C36F5FA933C36F6F9853631F8FA7F342FFAF97D342EFAF97D342EFCF97C342EFDFA7C342EFFFA863832
00FB9F463D01FBA0463E03FBAF4E4405FAB7524806FABA544907FABB544909FBB953480AFBBF564B0CFAD662540DFBE169590EFAE169590FFBE2695A
11FBE6705E13FBE7756014FBE7766116FBE7746017FBE9796319FBE7766119FBE776611BFBE87A641CFBE777621EFBE673601FFAE8746021FBE5725F
22FBE8786224FBE7766125FAE6756026FBE4725F28FBE36D5C29FBDF67582BFBE067582CFBE067582EFBE26A5A2FFBE2685931FBE26E5F32FADE6F5F
33FBD2615335FBE6766536FADE6F5F38FBDD6C5C39FAE271613BFBF5B0983CFAF6B0983DFBEDA8913FFBEEA99240FBECA89142FBE0A18B43FBE2A28D
44FAE2A28C45FBF2AD9648FBEBA99349FBECAA934AFBE4A38E4BFBE6A58F4DFBEBA9934EFAE4A38E50FBEFAC9651FBE3A38D53FAD5988454FBD69A85
55FBDFA18C57FBD79A8659FADA9E895AFADA9D885BFBDC917E5DFBDB9E8A5EFBDD9F8A60FADEA49061FAE9AD9862FBF1AE9963FBFBB7A065FBE5A893
67FBD69D8A68FBECAE9A6AFBEDAE9A6BFADAA3916CFBE8AC986DFBDBA28F6FFBE3AA9770FBF3B6A272FBE4AA9774FBD49F8C75FBD39F8D76FAF1B4A0
78FBE6AC9879FBEAAE9A7BFAF6B5A17CFBE9AD997DFAF8B49F7FFAEBB09B80FBE8AC9882FBE1A08E83FBE4A49184FBDA968586FBDD8D7E88FAD77569
88FAD775698AFBECAF9B8BFBECB09B8DFADB6C5C8FFBCC98868FFBCC988692FBDFA59192FBDFA59194FBE7AB9795FBF6B7A197FBD7998698FBD07D6C
9AFACE72639BFAD7695C9CFAD160529EFBCC675A9FFBD06557A1FAC98776A2FBC6584CA4FBD76958A5FBBD5B4DA6FBCD5E51A8FBDE8668A9FBC9785D
ABFBDF7A62ACFBDD7F64AEFACC755CAFFBD78265B1FBBF6D56B2FBB36651B4FBC96A56B5FBB25849B6FBB25849B8FAC36955B9FBC46854BBFBC9725A
BCFBBF7057BEFBB76852BFFAAF6750C1FBA05C49C2FBB1604DC3FBBA6551C5FBBF6753C6FBCE6C58C8FBBD6250C9FABA6350CBFABB604ECCFBC56251
CDFAB6584ACFFB9D4B3FD0FBAF5346D1FBBE564AD3FB98443BD5FB9B433BD6FBAC4B41D7FBA4473ED8FBA74A40DAFAA84940DBFAAE4C42DDFA8E3D36
DEFB8E3D36E0FB883A33E1FB8B3B34E3FB78332DE4FB78312CE5FA6F2E29E7FA823530E8FB7F342FEAFB853631EBFB823530EDFB722F2AEEFB75302B
EFFB75322CF0FB712F2AF2FA7F342FF4FB823630F5FA933C36F7FB7D332EF8FB853631F9FB7F342FFBFB6E2C28FCFA863832FDFB863832FFFB823630
00FCA0473E02FCAF4E4403FCB7524805FCBB544906FCBD554A07FCB8534809FCBE564A0AFCD260530BFCDD66570CFCE169590FFDE6705E10FCE6705E
11FCE6705E12FCE7746014FCE7746016FCE8786317FCE7756118FCE776611AFCE87A631CFCE876611DFDE773601EFCE773601FFCE8786221FCE77561
22FCEA796324FCE8766125FDE36F5D27FCE46F5D28FCE2695929FCE168592BFCE268592CFCDB65562DFCE269592FFCE2695A30FCDC685932FDD86557
34FCE96F5F35FCE1746336FCE06A5B38FCE0706039FDEA99843AFCF4AD953CFCF1AC953DFCEEA9923EFDEEA99240FCF0AC9542FCE3A38D43FCE3A28D
45FCEAA69046FCE2A18B47FCE7A69049FCE8A7914AFCE9A8924BFDE7A6904DFCE2A28D4FFCE1A28C50FCEEAB9551FCE7A59053FCD0958154FCDFA18C
56FCE3A48F57FCD69A8558FCDB9E895AFCD993805CFCDD9F8A5DFCDA9E895EFCDD9E8960FCE4A59061FCD3988463FCD3998564FCEBAB9565FCEDAB95
67FCD3988468FCE9A99469FCEBAC966BFCF4B39D6CFCE7AA956EFCDA9F8C6FFCE9AB9770FCE5A89472FCF0B19C74FCDDA38F75FCF5B6A076FCEFB19C
78FDEDAE9979FCD19D8B7AFCE1A8957BFCE1A7947DFCE3A3907FFCE6A99680FDD79E8B81FCE0A59283FCDEA49185FCEAAD9986FCE1A69387FCE5A995
88FCF2B39E8AFCE0A5928CFCEAAD998DFCC792808EFCDEA49090FCDCA38F91FCE6AA9693FCECAE9994FCDAA18D96FCCC897897FCC3726498FCD49381
9AFCC1685A9BFCC668589DFCC85F509EFCCF5D50A0FCBE5449A1FCB45146A2FCC0564AA3FCC5584CA5FCC66251A7FCD36D59A8FCE38166AAFCC06E57
ABFCD8755EACFCD5775FADFCCF7B60AFFCCB785DB1FCBE6C56B3FCBF6B55B3FCBF6B55B5FCC16351B6FCAC5446B8FCBD6853B9FCC56B56BBFDCB6D58
BCFCCE795FBEFCB76A53BEFCB76A53C0FCAF6750C1FCB16B53C3FDB0604DC5FCBE6C56C6FCC46854C8FCBE6250C9FDC06351CAFCBA624FCCFCA85647
CDFCC05E4FCEFCB05547D0FC95483DD1FDB25547D3FCA04A3FD4FC96433AD6FCA0463DD7FCAF4C42D9FCA6483FDAFCB24C43DCFCA94940DDFCA7483F
DEFDA3473EE0FC853832E1FC8B3B34E2FC8E3C35E4FC76322CE6FC76302BE7FC6E2E29E8FC79312DE9FC7C332EEBFC893732ECFC7E342FEEFC722F2A
EFFC74302BF1FD78332DF3FC76312CF4FC7F342FF5FC813530F7FC923B36F8FC7E332EFAFC7F342FFBFC77302CFCFC6E2C28FDFC7D342EFFFC7D342E
00FEAF4E4401FDAF4E4403FEBB544904FDBB544905FEB7524807FDB8534809FDD15F520AFEE168590BFECF5F510CFEE167590EFDE46C5C10FEE6735F
11FEE8796313FDE7746014FDE6725F16FDE8756117FEE8796318FDE87A631AFEE775611BFEE675601CFDE775611EFEE879631FFDE7766120FEE67761
23FDE8766124FEE6725F25FDE36F5D26FDE6705E28FEE3685929FEDF67582AFEE067582CFEE26A5A2EFEE168592FFDE3695A30FEDE6E5E32FDD86557
33FEE8746335FEE16B5B36FDE06D5D38FDE8867339FDEA99843AFDF3AE963CFDEDA8913DFDEAA68F3FFEF0AB9540FDE8A69042FDE2A38D43FEEEAA94
44FEEAA69046FEE5A58F47FEE7A69049FEEEAB954AFEE8A6904BFEE2A28C4DFEDE9F8A4FFDECAA944FFEEFAC9651FEE9A89253FEDB9E8954FDDB9E89
55FDE6A59057FED5998558FEDA9E895AFEDE94805BFEE1A18C5CFED89C875EFDE1A18C5FFEE0A28D61FDD99D8962FDD99D8864FDE4A48F65FDE7A690
67FEE7A69068FEE8A79169FEEBA9936BFDDC9F8A6CFDE6A7916EFDE1A48F6FFDF0B09A71FDEAAB9672FDF0B09A73FEEFAD9775FEE5A69277FEE7A893
78FEEAAA9579FDFAB8A27BFEF3B29C7CFEFBB8A27EFEDEA38F7FFEDDA28E81FDE0A59282FEDDA18D83FEE5A99384FDECAD9986FDE1A59288FDD69D8A
89FEE3A6918AFDE8AB968CFED699868DFDDF80718FFDE7A99590FDCE887891FDD79C8992FDE4A69294FDD6968395FDC9756697FDCF8A7898FED49884
9AFED5806D9CFEBD5B4D9DFDCA63539EFDC65A4DA0FEC0564AA1FEB75147A2FEB04F45A4FEC95C4FA5FED56957A6FDB85548A8FED9725DAAFEC9775D
ABFEBE6853ADFEDC7E63ADFEDC7E63AFFEC9715AB1FDBF7058B2FEBE6C55B3FEBA6B54B5FEBF6452B6FDAD5547B8FDC26954B9FDBE6753BAFDC26753
BCFECA7059BEFECE795EBFFEB76A53C0FDBB6B55C2FDA15D49C3FDB0604DC4FEAF5F4CC6FEBB6C55C7FDCA6956C9FDC06351CAFEC86955CCFEC06552
CDFDC36352CFFEAD5547D0FEAC5346D1FE97483DD3FD9C473DD4FEA0493FD6FE934139D7FE9A433BD9FDA1473EDAFDA2473EDBFDB44D44DDFEA94940
DEFEAE4C42E0FE8E3D36E1FD833731E3FE8B3B34E4FD873932E5FE7B342FE7FE742F2BE8FE722F2AEAFD78312CEBFE732F2BECFD8A3833EEFE75302B
EFFD722F2BF0FE73302BF2FE79332DF4FE702F2AF5FD80342FF7FE7F342FF8FD913B35F9FE903A35FBFE853631FCFD77302CFEFE6E2C28FFFE7D342E
00FFB7524801FFBA534903FFBD554A04FFB7524805FFB7524808FFDC655709FFE168590AFFCE5E510BFFE168590DFFE56F5D0EFFE6725F10FFE87963
11FFE7756112FFE6735F14FFE8776215FFE7756117FFE9796318FFE97A631AFFE675601BFFE874601DFFE979631EFFE5725F20FFE8796321FFE87661
22FFE6766123FFE4735F25FFE46F5D27FFE0675828FFE1685929FFE268592BFFE269592CFFE2695A2EFFDE68592FFFE0706131FFD8695A32FFE36C5D
34FFE36D5E34FFE36D5E36FFE3706037FFEB907C39FFF3AE963AFFF5AF973CFFE9A68F3DFFEEA9923EFFECA79140FFE0A18B41FFE2A38D43FFF0AB94
45FFE1A18C46FFE8A69047FFEAA89248FFE9A7914AFFE7A6904CFFE3A38D4DFFD699844EFFE5A58F50FFEBA99351FFDC9E8953FFDD9F8A54FFE4A48E
55FFE3A48E57FFDB9E8959FFD996825AFFDC917E5BFFDFA08B5DFFDD9F8A5EFFDB9C875FFFE4A59061FFDEA08B63FFE7A89263FFE7A89265FFE0A18B
67FFEAA89268FFE4A38E69FFEAA8926BFFE9A7926CFFD89B866EFFF5B19A6FFFDC9D8871FFDE9F8A72FFDFA08B74FFEDAA9475FFE0A08B77FFEDAA94
78FFE4A58E79FFE4A58F7AFFD69B857CFFF1B0987DFFE4A7907FFFE2A48E80FFDFA18C82FFD89C8783FFD79A8685FFD79A8686FFF2B09A88FFDC9E89
89FFDD9F8A8AFFD094818BFFD69A858DFFCB917E8EFFD79A8690FFD4998591FFE1A28E93FFD79B8894FFDEA08B95FFE6A69197FFD99C8898FFD09582
9AFFDA89759BFFC7715F9DFFD96D5B9EFFC1594CA0FFBB5449A1FFBC5349A3FFC1564BA4FFC5594DA5FFDB6B59A6FFC35F50A8FFD36D59A9FFE38266
ABFFC06F57ACFFD6735DAEFFD47D62AFFFC8735BB1FFD08163B2FFBE6E56B4FFB66651B5FFC46754B6FFCA6955B8FFB15849B9FFBF6853BAFFBE6753
BCFFCC6E58BDFFC9735BBFFFBF7058C0FFB76852C2FFB26A53C3FFA35F4AC5FFB66350C6FFBA6B54C7FFC26B55C9FFB55D4CCAFFBF6451CCFFBA6350
CDFFBA6350CFFFC26050D0FFB25648D2FF9A4A3ED3FFA84D42D4FFA74C41D6FF95433AD7FF97423AD8FF9D443CDAFFA3473EDCFFAB4A41DDFFA3463E
DFFFAB4B41DFFFAB4B41E1FF8F3D36E2FF8A3B34E4FF893A34E6FF76332DE7FF73302BE8FF76302BE9FF702E2AEBFF843530ECFF712E2AEEFF8A3832
EFFF712F2AF1FF75302BF2FF712F2AF4FF6F2E29F5FF71302AF6FF78312CF8FF7E342FF9FF8B3933FAFF8E3A34FCFF853631FEFF77302CFFFF6E2C28
}
\drawBodyMesh{\violetMesh}{%
00004837680200473667030047366704004535650500463665070042326108004233610A003829570C003627540D003325520E003729551000382955
1100382A55130041325D14003D2F5915003E2F5917003E305919003A2C5419003A2C541B003A2D531C003A2D531E00473B5C2000463B572100493E58
2200473D5823004237552500463B5726004136542800453A562A00483D572B00463C562C00473D562D00443A552F003D31513100382C4D3100382C4D
3300362A4B35004137523600473D553800382D4C39004439533A00453B543C003B304F3D003A2E4E3F00453B5440003F345141003B304F4300362B4B
45003F345146003E3451470040365249004339534A00453B544B00463D554D004A41574F00473E555000473D5551004A40565200493F565400443A54
5500433953570042385358004339535A003D32505B003F35515D004238535E00463C545F00483F566100453B5462003F3451640031264665002F2445
670035294A6800352A4A6A003C304F6B00443A546C003C304F6E003428496F003B304F7000372B4C72002D22427300291F3F75002B204076002C2141
780033284879002D22427A002A1F3F7C002F24447D002D22427F003227478100362A4B82003529498300352A4A850033284886003429488700342949
8900473D558B004E45588B004E45588D00493F568F003E33518F003E33519100473D559300392D4E9400362B4B96004237529700483F569800483F56
9A004237529B004035529C004339539E00463C559F00443A54A100443A54A300433853A400443953A600463C55A600463C55A800483F56AA00494056
AB0050485AAD004D4458AE004A4157AF00453B54B100423752B200453B54B400483E55B500473E55B7004A4157B800473D55B9004B4257BA004C4358
BC00494056BE00453B54BF00463C54C000453B54C2003A2F4FC3003E3250C4003B304FC6003D3250C800413652C9003D3250CA003F3451CC003E3351
CD00463C54CF00433853D0003F3451D1003E3351D3003C3150D4003F3451D6003B2F4FD7003A2F4FD800392D4EDA00372B4CDB00382D4DDD00362A4B
DE00362A4BE0002E2343E1002B2041E2002E2343E4002E2444E5002D2243E600322748E800362A4BEA00312647EB00312646EC00342949ED00392D4E
EF00342949F100322747F200372C4CF300382C4DF500352A4AF60035294AF8003B2F4FF9003A2F4FFA00372C4CFC0035294AFE00372B4CFF00382C4D
00014737680202483768030147366704014736670501453565070144346408024434630A024334620C023829560D013526530E013426520F02352653
11023729551202392A56140142335E150242335E16013D2F591902392C541902392C541B01372A511D013A2D531E023B2E541F01483C5C2102463B58
2202493E582302493F582501453A562701423755280143385529024338552B014439552C01483E572D02473D562F023E33523101392E4E3202382D4E
3402372C4C35013F3551360242375238014339533902382D4C3B014439533C014035513D01382D4D3E02392D4D4002453B5441023F34514301392D4D
45013D325046013E335147013F345149024237524A01443A544C01473D554D014A41574E024A40565001473E555101483F565302483F565401453B54
5502433953570143395359024137525A013D32505B013F34515D024238535E024237536002483F566101453B54620141375263013A2E4E6501302545
67023429486801362B4B6A01392D4D6B014238536C023D344D6D01362B4B70012F24447002291E3D72013126467401271D3D7501281E3D7601271D3C
7801291F3E79012E23437A013227467C02372C4A7D024138507F02463D528002453B518102463E52830240364F8501443A528602463D528702473E53
88024940548A013E334F8C014035508D023C324E8E014238529001473E559101463D559301382D4D940242385196014339539702463D559902453B54
9902453B549B013F35519D01483F569F01453B54A001463D55A102443A53A301433953A401453B54A501483E55A702463C55A8014A4157AA024E4559
AB0150485AAC014F4759AE02463C54AF02433953B102443A54B201463C55B301463C55B502483F56B6024A4156B801483F56B9024D4458BB02494056
BC02483E55BD01463C55BE01453B54C001453B54C1013E3351C4013A2E4FC5013D3250C6013D3250C801403552C9023F3551CA01413652CC02473D55
CD02453B54CE02413652D0013F3451D1023A2F4FD3013E3351D4023D3250D6013A2E4FD701392E4ED901362B4BDA01382C4DDB02382C4DDC02362A4B
DE02312546E0012B2041E102312646E3012F2445E4012E2343E601332848E702342949E802322747E901322647EB02382C4DEC01382D4DEE01352A4A
F002372B4CF102382D4DF201382D4DF402342949F502352A4AF7023B2F4FF802372C4CF901372C4CFA01372C4CFC01372C4CFD01372B4CFF02392D4E
00034837690103463567030348376804034737680603463666080244346309034434630A034232610C033E2F5D0D033829560E033829560F03362854
11033829551303392B5614023F305B150340315C17033E2F59190340325B1A033A2C551B033C2E561D03372A511E033B2E541F033E31562102463B58
2203453A572403483E582502423755260344395628034338552A03453A562B03453B562C03483D572E03473D562F03443A5531023C315032033A2F4F
3403372C4C3503352A4A36033F355137034238533903463C543A033B304F3C03443A543D034035523F034137524002453B544103443A5443033C3150
4503372B4C46033D325047033F345148024136524A034238534B03443A544D03483E564F034A41575003483F565103473D5552034A41575403453B54
5503443A545703443A5358034238535A023D32505B033C31505C034035515E024237536003483E556103463C55620242385363033B304F65033A304C
66033A2F4B68023B304F6903281E3D6B032C21416C032D22416D032E23436F032B2140710330264572032E234274032B214075032E23427603332847
780331264579032F24437B032A1F3E7C02372C4A7E034239507F03423950810340364F820341384F830240364F8403443B518503443B51870341374F
88034138508B0340364F8B0340364F8D033D334E8E033D324D90033A2F4C92033F354F92033F354F9403382E4B950334294897033E334F9803423851
9A034339529B024036529C03483F569E03443A549F03473D55A103443953A303443A53A403473D55A503463C55A603423752A8034B4257A903494056
AB034F4759AD03494056AE03453B54AF02433953B003423853B203453B54B403473E55B502483F56B703483F56B8034B4257B9034B4157BB034A4156
BC03463D55BD03453B54BF03453B54C0033E3351C2033C3150C3033A2E4EC4033D3250C603413752C7033F3451C903413652CA033E3351CC02473D55
CD03433953CF023F3451D0033B304FD1033C3150D3033E3351D4033A2F4FD5033A2F4FD703372C4CD803372B4CDA03392E4EDB03352A4BDD03332848
DE032D2242E003302545E103302545E3032F2445E403332848E503342949E703322748E803312646EA03372C4CEB033A2E4FEC03382C4DEE03312646
F002372B4CF10335294AF203362A4BF403352A4AF5033A2F4FF703382C4DF803372B4CFA03372C4CFB02372C4CFC02372B4CFE03392D4EFF033B2F4F
00044B3A6C0104483769030447376804044837680604463667070446366608044535640A044434630C044434620D054434620E043729561004362754
1104362754120438295514053728541505392B5616053C2D5818043E2F5919043E30591B053E30591D053A2C541E04392B521F043A2D532104473B5C
2204483C5B2405483E582505493E582704453A562804453B5629044136542B04453B562C04483E572D044439552F05473D56300542385432053C3050
3304392D4E3405382C4D37044136523804453B543904483E553A04392E4D3C044439533D044137523F05382D4D4004473D554205443A5343043D3250
4504372B4C4605372C4C47043F345148043E33514A044237524C04453B544D04473D554E044A41565004493F565104473E5553044A40565404463C54
5504453B545704443A5458044338535A043F34515B043D31505D044036525E044238536004362B4961043429486204352A4964053529496504291F3E
6704291F3E6805382E4A6A053025446B042F24446C042C21406E052C21406F042B203F7104281E3C7204291F3E73042C224175043025457604312645
78052F244379043429477B042E23427C053B304C7D0440364E7F04453C5180043F354E82043E354E8305372D4A84043F354E860441374F88043E344E
88043E344E8A044239508C04382D4B8D042F25448E043025449005312645910530254493043C324C9404372D4A96043E354E970440364F9905352A48
9A044036509B044238519D044036509E044339529F05403650A104443A54A204433853A404483E55A604423853A7044A4156A8044A4157AA0450485A
AB054E4559AC044C4357AD04473E55AF04433953B104453B54B204473D55B304473E55B505494056B604473D55B8054B4257B904473E55BB04483F56
BC04453B54BE04453B54BF04423853C1043E3351C2043B304FC3043C3150C505413752C604403552C7043E3451C904413652CA04423853CC04443A54
CD04403552CF043C3050D0043B2F4FD2043E3351D3053A2E4ED4043A2E4FD604372C4CD704362B4BD804382D4DDA04362B4BDC04332848DD042E2343
DF05312647E004302545E1052D2243E205322748E405352A4AE50435294AE705312647E904372B4CEA04392E4EEB04392D4EED0534294AEE04362A4B
EF04382D4DF004352A4AF204352A4AF4043A2F4FF5043B304FF704372B4CF804352A4AF904372C4CFB04382C4DFC05392D4EFD04392D4EFF053D3250
00064F3E7001064D3C6E030649386A04054837680506483768070647376809054535640A064535640C064334630C064334630E053C2D5A1006372856
1106372855130636285414063729551505392B56170541325D19053E2F591A063E2F591B053E30591C063D2F581E063A2C541F053A2D54210543365A
2205483C5C2305463B592505493E582606493F582805443A5629054338552B064338552C06443A552D06453B562F05473D563006473D5632063D3151
34063A2E4F3506382D4E3605362A4B37053B304F3905463C553A05453B543C05453B543D064238533F063D325040063A2E4E4206453B5443063F3451
44063E33504606372B4C47063B2F4F49063F34514A064137524B064237524C06443A544E05493F5650064A40565106483F5653064A40565405483F56
5505453B545606443A5458054339535A064035505B063E344F5D063026445E062B21405F062E234361063328476206382E4B64053529496505382E4B
6706352A486806382D4A6906382E4A6B063429486C052B203F6E063328466F062E234271062C214072052E234273062C214075052F244376063A304B
770631264579062A203E7A062F25427C053B304C7E063F354D7F0640374E80053D334D81053D334C83063E344D8505392E4B86063C324C8806332846
89063429488A05392E4A8C062C21408D062C21408E053127469005312645910631274592062E23429405261C3B9606261C3A97053126459806281E3D
9A06291E3D9B053E344E9C06352A499E053D334E9F05403650A1063C324EA2063D334EA406433A52A605453B54A705494056A805494056AA064F4759
AB064C4358AC06493F56AE06433953AF06433853B006463C55B206483F56B406494056B506473D55B605483F56B806483E55B906494056BA06483F56
BC06463C54BD06453B54BF063B2F4FC0063E3351C1063B304FC406413652C406413652C6063F3451C706413652C906443A54CB06423853CB06423853
CD063E3451CF053A2F4FD0063F3451D2053D3250D3063A2E4FD406382D4DD606372B4CD706392E4ED905372C4CDA06362A4BDB05342949DD062D2242
DE052E2343E0062E2343E106312647E205322748E406342949E505342849E706352A4AE805362B4BEA053A2E4EEB05322647EC06342849EE06362B4B
F006362B4BF106352A4AF2063A2E4EF406382D4DF506372B4CF606352A4AF806372B4CF906382C4DFB06392D4EFC063B2F4FFE053B304FFF053D3250
000755437601074F3E7103074B3A6C040749386A0607483768080747376809074636660A074636660B074535640D084535650E0741326010073A2B59
11073728561207362855140737285516073829551707382A5518073D2F5A1A073D2F591B073D2F591C073F315A1E073C2E561F07392C5421073A2D53
22073D305524074A3F5C2507453A572608463B5728074237552907453A562B074136542C074338552E07483E572F074439553107453B5532073F3452
34073D31513507392D4E3607362B4B3707372C4D39074137523A07473D553C07382D4D3D07453B543F074035524007382D4D41074136524307443A53
45073D32504607382D4D4707372B4C49073F34514A074035524C074339534D07453B544F074A40564F074A405651084A41575307483E5654074A4157
560743395257072E244259072D22425A072F24435B073025445C073227465E072E234360072C224161083329476307362B4964073A2F4B65073F354E
67073E344D6807382E4A6908382E4A6B07352A496C073227456E07291F3D6F072A1F3E70072A203F720730254474072E244275072A203E77072E2441
7807392F497A0741384E7B073F354D7C073E344D7E073A304B7F073B314B8007392E4A82073C324C83073C324C840740364E86073B314B8707332846
8807362B488A073025438C07281D3C8D07261C3A8F07281D3C90072A1F3E91072F2443930731264594072B203F96082D22419707281E3D9907271D3B
9A07271C3B9B07251B399C07281E3D9E073B304C9F07423950A107302544A207382D4BA407463D52A507423951A607392E4BA807433952AA074D4558
AB074B4257AC07473D55AE07423853AF07443A54B107473E55B207473D55B307483E56B507483E55B6074B4257B7074B4357B9074A4056BA07473D55
BC07463C55BE073D3250BF073C304FC0073B304FC2073E3250C3073E3351C407413652C6073F3451C707423752C807403551CA07453B54CB07403551
CD073C3050CE073B2F4FD0073E3351D2073A2E4FD308382C4DD507372B4CD507372B4CD807352A4BD807352A4BDA07332848DB072D2242DD07302546
DE07302546E007302545E107332848E307342949E407322647E507312646E607342949E8073A2E4EEA07302546EB07332848ED07362B4BEE0735294A
F00735294AF1073A2E4EF2073C3050F407362B4BF507352A4AF607372C4CF807382C4DF907372B4CFB073B2F4FFC073C304FFE0834294AFF0734294A
000858467A020956447703084D3C6E04084B3A6C0608453566070945356609094837680A084636660B094636660D094535640E084333621009413260
1109433361120938295714093628551609372955170937285419083E305B1A0842335E1B083E2F5A1D0840325B1E0940325B2008392C532008392C53
22083B2E542408473A5C2509483C5C2709483E582808453B5729084338552B09453A562C084338552E094439552F09453B563009473D573209473D56
330943385435093D32513609392E4E3808352A4A39084036523B09473E553C084338533D09382C4C3F09443A5440083E33504208463C554308453B54
44083F345146083E34514709382D4D49083E33514A083F34514B094036524D09443A544F08483E565009443B5351093228455208473D5554093B304D
5509382E4B5708362B4A59083126455A082E23435B08382E4B5D082A1F3E5E09291E3D5F08241A3961092C214062092B213F6409372C496509382E4B
66082F254368083B314B6908382E4A6B093126456D082A1F3E6D09382E496F08382D497108352A4872092D224074093C334C7508281E3B760941384E
780840374E79093A304B7B08453C507C093E344C7E083D334C7F09392E4A81093B314B81083B304B83083E354D84093C324C8608392F4A87093D334C
89093126448A092A203E8B09251B398D082D22418F092A1F3E90092A203E91092C214093092F244394082D234196082D224197092D234198082C2240
9A092C22409B08281E3C9C092C21409E093D334DA0083B314CA1093C324DA20841374FA4093F364EA5093E344EA709312645A8083C314EAA09302644
AB08433952AD08433953AE09463C54AF08463C54B008453B54B208473E55B308494056B5094B4257B6084D4458B8094A4056B909473D55BB09463C55
BC09463C54BE083B2F4FBF083E3351C0093A2E4FC209403552C309413652C509403652C608413652C809453B54C909433953CA09403552CC083D3250
CD093B304FCF093E3351D0083D3250D1093A2E4ED309372B4CD408362B4BD6083A2E4FD709352A4AD809342949DA092B2040DC082F2444DC082F2444
DE092E2344E008332848E108342949E209322748E409332748E508332848E608382D4DE809302546E909322747EB09372C4CEC09342949EE0935294A
EF0835294AF109392D4EF208392D4DF409372C4CF509372B4CF608372B4CF708382C4DFA093C304FFB093C3150FC09382C4DFE0834294AFF08312646
000A5C4A7E020A59477A030A564478050A4D3C6E060A4B3A6C070A49386A090A4837680A0A4837680B0A4737670D0A4635660E0A453564100A433362
110A413260120A423361140A382957150A362855170A372955180A372955190A392A561B0A40315C1C0A40315C1E0A3E30591F0A3F315A210A3A2C54
220A372A51240A3A2D53250A45385B270A463B58280A493E58290A493F582B0A4338552D0A4136542D0A4136542F0A453B56300A483E57320A483E57
340A3F3452350A3C3050370A382D4D370A382D4D390A362A4B3A0A3D32503C0A463C553D0A443A533F0A433853400A433853410A3E3351430A453B54
450A3F3451460A3D3250480A372C4C480A372C4C4A0A3E33514B0A3F34514D0A3F35504E0A3F3550500A3A304B510A2F2542520A2B2140540A332848
560A312645570A2A1F3F590A2B21405A0A2E23425B0A2D22415C0A2C22415E0A281D3C600A2B2140610A2E2342620A322746640A362B49650A382E4B
660A3A304C680A3A304B690A392F4B6B0A362B486C0A392F4B6E0A3429476F0A372D49710A382E4A720A392F4A730A382D4A750A3B314B760A3A304B
780A41384E790A3D334C7A0A3C324C7C0A41374E7E0A3C334C7E0A3C334C810A3B314B810A3B314B830A382D49850A332846860A352A48870A372C49
890A3025438B0A2C22408C0A2C22408D0A271C3B8F0A271D3B8F0A271D3B910A2A1F3E920A271D3B940A2A1F3E960A2C2140970A2F2543990A2B203F
9A0A281E3C9B0A241A389D0A3228469E0A3B304B9F0A42394FA10A3F354DA20A40374EA40A3F364EA50A392E4BA70A302544A80A2B2140AA0A2E2342
AB0A2C2141AC0A322746AE0A433951AF0A463C53B10A473E55B20A483E56B30A483F56B50A4C4357B70A483F56B80A494056B90A453B54BA0A463C54
BC0A413652BD0A3B304FBF0A3B2F4FC10A3D3250C20A413652C30A3F3451C50A413752C60A3E3351C80A463C55C80A463C55CA0A3E3351CB0A3C3150
CD0A3E3351CF0A3C3150D00A3A2F4FD10A392D4ED30A372B4CD50A392D4ED50A392D4ED70A362A4BD90A2C2141DA0A2D2242DC0A2F2444DD0A2D2243
DE0A322748E00A352A4AE10A332848E20A312646E40A372C4CE50A3A2E4FE70A302546E80A312647EA0A382C4DEB0A34294AED0A35294AEE0A382C4D
F00A392D4EF10A362B4BF20A352A4AF40A372B4CF50A382C4DF60A372B4CF80A3B304FF90A3C3050FB0A382C4DFC0A342949FD0A312646FF0A322748
000B5A487C010C5A477C030C59467A040B574578050C574579070B4B3A6C080B49396A0A0C4535660C0B4737670D0C4737670E0C463667100B463665
110B433362130B423261140B382957150B382957170B342652180B3829551A0B392B561B0C392B571D0B3E305A1E0B3E2F591F0B3E305A210B3A2D55
220B3A2C54230B372A51250C3B2E54270C463A5C280B453A57290C463B572B0C453A562D0B453A562D0B453A562F0B423754310C453B56320B453A55
330C473C56350B3D3251360B3D3251380C392D4E390B372B4C3B0C382D4D3C0B453C543D0C473D553F0B433853400B453B54420C3F3451430B3E3451
450B443A54460C3F3451470C3D3150480C3D32504A0C2A1F3F4B0B3C314F4D0C2C21414F0B2E2343500B332848510B3C324D520B3A304C540C2E2343
560C291E3F570B271C3B590B291F3E5A0C2A1E415B0B261C3B5D0B251B3A5E0B2A1F3E600B322746610B342948630B372C4B640B352A49650B332847
660B322846680C413556690C4337566B0B42394F6C0B42394F6E0C473D55700B3B314B700C483F54720C443B50730B3D334C750B40374E760B41374E
780B3E344C790C40374E7B0C3F354D7C0C3F364D7E0C3C324B7E0B382E4A800B3A304B820C42394E830B3B314B850C392F4A860B2F2443870B2F2443
890B271D3B8A0C2C213F8C0C3429478D0B3328478E0C312644900B2B213F910C2E2341930B261C3A940B2B213F960B302544970B372C49990B40374E
9A0B3F364D9B0B2F24429C0B281E3C9F0B3C324CA00B382D4AA10B2E2342A20B40374EA40C433A50A50B433A50A70C42384FA80C40374EA90B322745
AB0C42384FAD0B3D334DAE0C3B304CAF0C3D334DB10C40364FB20B443A52B40B4B4257B50B4C4358B60C483F55B80B473D55B90C463C54BB0B463C54
BC0C3B304FBE0B3B304FBF0C3D3250C00B3D3250C20B403552C30C3F3451C50C403552C60B443A54C70B453B54C90B3E3451CA0B3E3351CB0B3A2F4F
CE0B3D3250CF0C392E4ED00B392E4ED20C382C4DD30C3A2E4ED40C372B4CD50B362A4BD70B332848D80B2D2242DA0C302545DC0C302546DD0C332848
DE0B332848E00B342849E10C312646E30B372B4CE40C392E4EE60B312546E70B312646E80B372B4CEA0B34294AEB0B352A4BEC0B35294AEE0B3C3050
EF0C362B4BF10C372B4CF20C372B4CF40C372B4CF50C392D4EF70B3B304FF80C3C314FFA0B382C4DFA0C342849FC0C322748FE0B322748FF0C352A4A
000C574579020D5A477B030D5C497D040D59467A060D584679070D514072080D4D3C6F0A0D4A396B0B0C4837680D0D4837680F0D4736670F0D473667
110D453565120D463665140D423261150D413260170D382956190C382955190D3527541B0D3628541C0D392B561E0D40325D1F0D3D2F59210D40315B
230D3C2E56240D392C53250D372A51260C3E3157280C483D5B2A0D483E582B0D493F582C0D4237552D0D4237552F0D433855300D433955320C473D57
330D443A55350D443955360D3E3352380D3B3050390D382C4D3A0C372C4D3B0D352A4A3D0D463C543E0D463D55400D403551420D413652430D3B2F4F
440D3D3250450D463D55470D382D4C490D2D23424A0D2B20404B0D271D3C4D0D3227464E0D362B4B500C3D334E510D382C4F520D382C50540D2D2145
560D3A2D53570D3F3157590D31244A5A0D2E22485B0D392B525D0D4A3D5F5E0D43355C5F0D3B2D54610C392C51620D473A5D630D564A65650C392D50
660D514662680D473A5D6A0D493D5D6B0C463B576D0D50455F6D0D50455F6F0D50465E700D4C425C720D473C58740D453A55750D453B54760D413751
780D3D334D790D3A2F4B7B0D3D334C7C0D3C334C7D0D382E497F0D372D49800C382D49820D362B48830D392F4A840D372D49860D2F2443880C312644
890D2D22418B0C3227468B0D2D22418D0C3127458F0D2E24428F0D2E2442910D2B203E930D251B39950D2E2342960C362B48970D312644990D362B48
9A0D352A479B0D3025439C0D3429479E0D3025439F0D342947A10C291F3DA20D362B48A40C433A50A50D40374EA60D3F364DA80D3E344DAA0D3C324C
AB0D3C324CAD0D41374FAE0D3F354EAF0D3B314CB00D3D334DB20D413850B30D40364FB50D312745B60D3F354FB80D443A54B90D463C55BB0C403652
BC0D3D3250BD0C3D3250BF0D3D3250C00D413652C20D3F3451C30C3F3451C50D443A54C60D453C54C70D423853C90C3F3451CA0C3C3050CC0C3E3351
CD0D3C3050CF0D392D4ED00D372C4CD10D372B4CD30D382C4DD40D352A4AD50C352A4AD70D2B2041D90D302545DA0D2F2444DB0D2F2445DD0D35294A
DE0D342949E00D312646E10D35294AE30D3A2E4EE40C392E4EE50D312646E70D382D4DE80D35294AE90D352A4AEB0D362B4BED0D392E4EEE0D362B4C
EF0D352A4AF10D372B4CF20D382C4DF40D392D4EF50C392D4EF70D3C304FF80D372C4CF90D342849FB0D322748FC0D332848FE0D352A4AFF0D392E4E
000E574479010E5A477C030E59477B040E5C497D060E59477A070E584679090E4E3D6F0A0E4B3A6C0C0E4535660C0E4535660F0E473767100E473667
110E453565130E463665140E433362150E423261170E382957180E382956190F3728561B0E3729551C0E3729551E0F382A551F0E41335E200E3E2F5A
220E40325B230E3B2D55250E392B53260E3A2C53280E44365B290E483D5C2A0E463B592C0F493E582E0F4338552F0E463B57300E413654320F433855
330E483F57350E473C56360E443954380E3D3251390E3A2E4F3A0E382C4D3B0E372C4C3E0E473D553F0E463D55400E3A2E4E410E453B54430E3F3551
450E413752460E362B4A470E2E2343480E3126454A0E3A2F4D4C0E3F33534D0E3E31554F0F45365F500E392C52510E382B52530E34274F540F463762
560E493B61570E3F315A580E382A535A0E3B2D565B0E3B2D565C0E4738605E0E3F315A5F0E40315B610E564969620E544768640E574B69650F584B6C
670E4C3F63680E483A61690E5043646B0F5649696D0E5044636D0E5044636F0E4D4161710F524565720F4D3F62740E4A3E5C750F46395D760E483D5A
780E3F3354790E3D31517B0E3B304E7C0E3C324C7D0E3C324C7F0E362C49810E3C324B810E3C324B830E332847850E312645860E342947870E302544
890E2B203F8A0E281D3B8C0E2A1F3E8D0E2A203E8F0E251A39900E251B39910E241A38920E271D3B940E2B213F960F392F4A970E332846980F3A304A
9A0E3127459B0E362C489D0E291F3D9E0F231937A00E382D49A10F42394EA20F41374EA40E3B314BA50E3C334CA60E3A304BA80E3E354DA90E3B314B
AB0F3F354DAC0E3E344DAD0F3D334DAF0E382D4AB10E3C314CB20F3C324DB40E392E4BB50E322745B60F261C3BB80E322846B90E382D4BBA0E403551
BC0E3D3250BE0E3D3250BF0E3D3250C00F403552C10E3E3250C30E413752C40E433953C60E423853C80E3E3351C90F3B304FCB0F3E3350CB0F3E3350
CD0E3A2E4ECE0E392E4ED00F382D4DD20E392E4ED30E362A4BD50E302545D60E2C2141D70E2E2343D90E2E2344DA0E2E2344DB0F342949DD0E342949
DE0E322747E00E342849E10F3A2E4EE30E322748E40E312546E50E352A4AE70F352A4AE80E352A4AEA0F3B304FEB0E3B304FEC0E392E4EEE0F362A4B
EF0F372B4CF10E382C4DF20E372B4CF30E392D4EF50E3C3150F70E372C4CF80E332849F90E312546FA0E322748FC0E362A4BFD0E362A4BFF0E3B304F
00105643790210554378031058467A041058467A06105C497E07105A477B09105846790A105241740C104B3A6C0D0F4534660E104534660F10483768
1110473768120F45356514104535651510463665171043336118103E2F5D1A103728561B103527531D103628541E103829551F0F3E2F5A211041325D
220F3E3059240F3A2D5525103B2D5526103A2C5428103A2D532A0F4B3F5D2B0F453A572C0F493E582D10483E582F0F453A563010453A563210433955
3310453A563410473D57360F473D563710433854390F3D31513A103B2F503C10372B4C3E0F4238533F10473D55400F3F355142103126454310342949
45102D2244460F2F2444471042355A491045375F4A104537604C104B3C654D105243694E0F4B3E6350103E2F5B51103D2E5952104737635410453662
55103F2F5C571041315E58103D2E5B5A1050406B5C0F493A655D0F40315C5E104F406A5F1057486E61105B4E71620F594B6D6310594B6F6510584A6E
660F54476A68105D5070691056486C6B0F5649696D105C4F6E6E10594C6C6F1054476A701056496A7210504366730F4A3D607510574A68770F473A5C
78104C3F61790F493D5C7B10483B5D7C104235597D1046395A7F10392D50800F3F354E8210392D4E8310382C4C8510362B488610392E4A8710382D49
890F2E23428A102D23418C10291F3D8D0F2C213F8E0F2C224090102F2443910F2C224092103026449410342A479510392E49970F3B314B98103A304A
9A0F392F499B10271D3B9D102016349E10261C3AA0103D344BA11042394EA210433A4FA40F3D334CA6103A304BA60F3A304BA8103C324CAA1040374E
AB103E344CAD0F3D334DAE0F3C314CB0103C324CB0103C324CB20F3C324DB40F3F354EB5103C324DB610291F3DB810382D4BB90F2C2241BA10291F3E
BC10251B3ABE0F3D3250BF0F413652C110413652C2103F3551C30F3E3451C50F453B54C60F403552C80F3C3050C90F3B304FCA103E3351CB0F3E3350
CD10382D4DCE10372C4CD00F382D4DD10F3A2F4FD30F362A4BD40F332748D5102B2041D70F312647D910312647DA0F332748DB10352A4ADC10332848
DE0F312646E00F382D4DE110342949E310332848E40F342949E50F382D4DE710342949E80F342949EA10392E4EEB0F392E4EED10362A4BEE0F362A4B
EF10382C4DF110392D4EF2103C3050F4103B304FF510362B4BF710302546F810322748F90F322748FA0F342949FC0F362A4BFD0F3A2E4FFF0F3A2E4F
00115B487E02115340750311554378041157457A061159477B07115C4A7E08115A487C0A115846790C114F3E700D114B3A6C0E114A396B1011483768
1111483768131147376714114635651611463665171142336219113E2E5D1A123C2D5B1B113728551D113728551E113728541F11382A56211140315C
22113F305B24113E305A25113D2F5826113B2D552811372A502A114033582B1243355A2C11473B5A2E11493F582F1142375530114338553211413654
33114339553511493F573611453A553711473C5639113D31513A113D32513B11392E4E3D11382C4D3F1142385340113A2F4E42112F244543112E2246
44113A2D53461143345D471145366049114535614A114435614C1155476E4D1150406B4E114C3C68501142325F5111483866531141315F54113A2A58
56113F2F5D57113C2C5A581140305E5A114E3D6C5B114837665D114F3F6C5E115A4B7260125747736111584971621157487164126B5E7C6511675A78
66116A5E79681160527469115F52736B115C4E716D115F52726D115F52726F115B4E6F71115C4F6F7211594C6D731155476B751156496A7611514467
78114739607911483A607B1147395F7C1145365E7D1144365C7F1144375B80114236588111392C518311372B4E8511322648861134284888112D2241
89113025438A112E23418B112C21408D112C213F8F112A1F3E90112D224191112F244293112D23419411281E3C95122B213F97113429469811392F49
9A112319379B112218369D112017359E11261C3AA011312744A11142394EA211453C4FA4113D344CA6113A304AA6113A304AA8113C334CA9113C324B
AB12433B4FAC113D334CAE1140374EAF1141374EB11141384EB2113D334CB4113F354EB5113D334DB6113E344EB811322746B9113B314BBB11261C3B
BC111B1130BE112D2241BF11423851C111423752C211403552C311463C55C511403552C6113E3451C8113D3250C911413652CB113A2E4ECB113A2E4E
CD11372C4CCE11372B4CD011382D4DD21134294AD3112F2444D4112B2141D5112E2344D7112F2444D911332848DA11362A4BDC11312646DD11322747
DF113A2E4FE011352A4BE111302546E211332748E411362A4BE511362A4BE61135294AE8113B2F4FE9113A2E4EEB11352A4AED11372B4CEE11382C4D
EF11372B4CF1113C3150F2113C3150F3113B304FF512312646F711332748F811352A4AF911352A4AFB113A2F4FFC113B2F4FFE113C304FFF123C3150
00125F4C82021257447A031357447A0413534176061259467B071359477B08125C4A7E0A135C497D0B1358467A0D135341740E124B3A6C1012453466
11124837681213483768141347376815124635651712463665181242336119134232611B123728561D133628551E123728551F123729552013372955
221241325D23123E2F5A25133E2F5927123C2E5628133C2E562912382B522A123A2D532C1345395C2D134A3F5C2F12483E5830124237553112453A56
33134338553512463C563612473D573712473D5639124136533B123C31503C133B30503E13372A4E3E12362B4B40133F315A4113392B5543123C2E57
4413493966461241325E4713503F6D49135949734A125748704B124E3E6B4D134C3B6B4E134D3B6C4F1349386851123B2B5A53123B2B5B54134B396A
5612493868571246366558124C3B6B5A124433635B124737675C125443715E126253786013574574611255447163125C4C7464126B5E7C6512685B7A
661263557768136254786A136556796B126759786C135D4D756E126052746F135A4A7271135A4B72721357487074135B4D7174135B4D71761242325E
771347376479134838647B124537607C1357496B7E12382B537F133F305A801237295182122A1D4483132F21498513372950861233274B881332254A
89133125498A132E22458C123025448D132E23428F132C214090122C214091132B213F93132B213F9412271C3A95122B213F9712281D3B99132B213F
99132B213F9B12241A389D12271D3B9E12271C3A9F13231937A11242394EA213443B4FA41340374DA51342394EA71340374DA8133F354CA9133F364D
AB12433B4FAD13433B4FAD13433B4FB0133B314BB1133F364DB213433A4FB4123F354DB5123E354DB7133D334DB812392F4AB913382E4BBA13352A48
BC133F354EBD121B1230BF12201635C013231938C113281E3DC312463C54C4133F3451C6123C3050C7133E3351C9133B304FCA123A2E4FCC12382C4D
CD13382C4DCF13362B4BD012362A4BD112362A4BD3132D2242D413322747D6122F2444D7122F2445D812332748DA12342949DB12312647DD13392E4E
DE123A2E4EE013312647E112322747E313352A4AE413362A4BE512352A4AE7123A2F4FE8123A2E4EE912372C4CEB12362A4BEC12372B4CEE13392D4E
EF12392D4EF1133B2F4FF2123B304FF312362A4BF512312646F712352A4BF81235294AF912372B4CFA133A2F4FFC123A2F4FFD133E3351FF123C3150
00145C497F0114614E8403145C497F041458457A05145442770714574479081459477C0A145B497D0B145D4A7E0D145846790E1453417410144B3A6C
11144B3A6C121444346514144837681514473768171446366618144636651A144232611B144334621C143A2B591E143628551F143425522114372954
2214392B57241441325D25143E2F5A26143E305928143B2D5529143A2D552B143A2D532C143C2F542E14493D5B2F14463B573014483E583214423755
341442375435144338553614463B563814453A553914473C563A144439553C14463B593D143B2E553F143F305B40143F305C411442325F43144C3C6A
44144737664614534271471457467449144130614A144534654C144231624D144130624F145A497750144E3D6F51144D3C6E521452417254145E4D79
5514513F7157144A386A5814402F615A145F4F7A5B1465557E5D1463537D5E145C4B795F1462517B61145D4C79621467587E631464547C65146C5E80
6614695A7E68146C5E7F6A145B4B766A145B4B766C1466577B6E145545726F1456457270145D4D7572145E4F7573145949727414594A72761452426E
781457486F791457486F7B144D3D687C144636627D1441325E7F143728538014392B558214392A5483143B2D56851430234B8614382A5287143A2C53
891433264C8A142E21468B142F22478D143125488E142F23459014271D3B9114271D3B9214291E3C9414291F3D9514281D3C971422193699142B213F
9A142C213F9B14281E3C9D14281D3B9E14251B399F14221836A114362C47A214423A4EA4143F364CA614392F4AA7143A304AA8143E344CA9143D344C
AB14443C4FAD14433B4FAE143F364DAF143A304AB0143B314BB2143F354DB41441384EB51440374EB7143A304BB7143A304BB91440374EBA1441384F
BC142C2140BE14332847BF14251A39C0141C1331C214261B3BC314291F3DC4143F3550C6143D3150C714413652C9143A2E4FCA14392D4ECC14372B4C
CD14392E4ECF14352A4AD014332848D2142B2141D314312646D414302545D614332748D714342849D914322747DA14312646DB14342949DD14392E4E
DF14312646E014372B4CE114372C4CE314372B4CE414352A4AE6143A2F4FE714372C4CE814362A4BEA14372B4CEB14382C4DED14392D4EEE143C3150
F0143A2F4FF114352A4AF214312647F414332748F514352A4BF61435294AF8143B304FF9143A2E4FFB143D3250FC143E3351FE143B2F4FFF143B304F
00155C498002155E4B8102155E4B81051559477C051559477C071553417609155A477C0A155745790C155D4A7E0D165C4A7E0E1659477B1015503E71
11154B3A6C1315443465141548376815154837681616483768181546366619154636661B154232611C154334621E153829571F153627542115382955
2315382A552315382A55251542335E27163E2F5928153F315A29153B2D552B15372A502D153F32572D153F32572F15473B5A3115493F583115493F58
3316433855351542375536164339553716443A553915463C563B16392B573C153D2F593D153829553F153F305E401546366542153F2F5E4315453564
441557467446155A4977481549376949164432654A164F3D714C154231634D166655814F165643785015503E71511642316552154C3B6D5416433266
5615513F7357154E3C6F5915604F7C5915604F7C5B156959815D1564547E5E1562517D5F1567577F61166A5A82621567577F64156E5F8265166C5C82
67165A487868155C4A78691664537E6B156A5B7F6C1560507A6E166A5B806F1562527A71165948767215574673731652407174155848737615574772
78164A396979163E2E5D7B1540315E7C153A2A577E154535627F15493965801546376382163B2C5883163A2B57851533254E86153C2E5787153B2D56
88153D2F578A1536284F8B1534274D8D152F22478E1636294F901633264B91162A1E429316271C3D9415291F3D96152A203E9715281E3C98152E2341
9A152F24439B152B203E9D15261C3A9E15251B39A015241A38A116322744A3153E354CA41540364DA5153D334BA616392F49A816443C4FA916453D50
AB1541384DAC153E354CAE163A304AAF15392F4AB1163D334CB2153E354DB3153F364DB51640364DB61641384EB8163B314BB9153C324CBB1640364E
BC153B304CBD15352B49BF153A304AC1151D1332C216231938C315231938C5152E2342C6153D324FC7153E3250C915392E4ECA15382C4DCC15392D4E
CD15392D4ECF16302545D0152F2444D1162E2343D315302545D515312647D615342849D716332848D815322748DA15332849DC153A2E4EDD15322647
DE15312646DF16382D4DE116382D4DE3163A2F4FE4153A2F4FE616362B4BE715362B4BE816372B4CEA15382C4DEB15372B4CEC15392D4EEE153D3150
F016312646F115312646F215322647F415352A4BF515352A4AF7163A2E4FF8153A2E4FF9153A2F4FFA153E3250FC153C304FFE153B304FFF153B304F
001764518801165B487F03175A477E04175C497F06175E4B81071655437809175240750A165A477C0B1759477C0C165A477C0E175C497D101758467A
11164F3E7112174F3E7014174B3A6C1516483768161748376818164737671A164636661B174636661C174434631E174333621F173829572117362754
23173729552416382A552517392A5627163E2F5928163E30592A173C2E572B173C2E562C17392C532D17392C522F1744385B30174A3E5C3217483E58
3317453A563417423755361745395738174B3C6639174B3C683B174232623C174130603D163F2F5D3E174A396A4017463567411757457743175A477A
4416574576461739285B471745336749175B487B4B176D5C864C175D4A7E4D175A477C4E175542784F17523F74511747356A5316402F635417443267
551749376C5717645281581662517F5A176452825B176654825D176553825E1764528160176A598461166A5A82621768578363166C5C83651763517F
6717614F7E68176655806A176D5D836B1667577F6D176E5F836E176E5F836F1768587F7116594876721655447474175A49777517503E6E76174A396A
771745346579174837677B174332627C174131607D174D3C6B7F175A4B7280175E507481175B4C7283175C4E718416382955861753446B8717473763
881742325E8A1740315C8C16382B528D173D2F578E173E3058901633264B91172D21469317271B3F95172C204295172C204297172A1F3E98162A203E
9A17261C3A9B172B203E9D17271D3B9E17261C3A9F17251B39A1172D2341A2173E354CA41741384DA617392F49A7163A304AA816443C4FA9173E344C
AB173F354CAD173D344CAE163A304AAF173D334BB1173E354CB2173B314BB4173E344CB5173F364DB7173F354DB7173F354DB9173A304BBB173D334C
BC1641384FBE173E344DBF173D334DC117372C49C216231938C3172D2241C416261C3BC617261C3BC817302545C917362B4BCA17372C4CCC17362B4B
CD17362A4BCF172C2142D0172D2243D117312646D3172F2445D417332848D617342949D717312646D817322747DA16382D4DDB163A2E4EDD17362A4B
DF1735294AE017362B4CE117352A4AE3173B2F4FE417372C4CE517362B4BE717372B4CE817382C4DEA17392D4EEB173C3050ED17392D4EEE1735294A
EF17312646F117322748F216322748F4173A2E4EF5173B304FF7173B304FF8163B2F4FF9163E3351FB173B304FFC173B304FFE17372B4CFF16372C4C
001865518901186451880318624E8505185E4B8105185E4B8108195F4C8208185C497F0A185240750B185543780D185745790E1958457A0F185B497D
111859467A121855437614194F3E7015194C3B6E171945346618184837681A184737671B184636661D184434631E184132601F184233612018382957
2218362854241836285425183829552618392B5628183E2F5A29193D2F592A183F315A2C183C2E562D18382B522F193A2D533119463A5C3218463B57
3419493B613518453A583618574A6C37185F517439183E2E5D3B183B2B5C3C183F2F603D1849386A3F184C3A6D401862507E411858457943185E4C7D
451962508246184D3B704718523F7549186958854A1872628A4C186350824D185340764E1858457B50185E4B8051184D3A71521848356B541848366C
55184B396F571854417658185F4C805A186D5C875C196552845D186452835E186553835F19705F8A611973628A62186E5D876319705F8966194F3C72
671858457A68185A477B6918614F7F6B186857826C185F4E7E6D186453806F1864537F70195442747218584677741848376A75183F2E607619584678
771847356779183F2E5F7A184231627C196050797D185442727F185C4C758018584972811852416E831856467085184F3F6B86184838658818473764
89184939658A184435608C183729538D183B2C568F18392B54901831234B911934264F9218281B42941932254C96182B204397182A1F419918221837
9A19291E3F9C182319379D18291E3C9E182A1F3D9F18251B39A119291F3DA2183E354CA418423A4EA6183D334BA6183D334BA8193F364CAA193C324B
AB183A304AAD183D334BAE183C334BAF183C324BB1183C324BB2183B314BB4193B314AB5183E344CB61840374DB71840374EB9183E354CBA183D334C
BC183E344CBD183A304BBF183B314BC0183B314CC1183D334CC319382D49C519342947C6181E1433C718221837C9182E2443CA18382D4DCC18352A4A
CD192E2344CF182C2141D018312647D2182E2343D318332848D41835294AD619312646D719362B4BD818372C4CDA18342949DB18302546DC18342949
DF18352A4ADF18352A4AE1183A2E4EE2183B304FE418372B4CE619382C4DE719372B4CE818372B4CEA183C3050EB183D3250EC18382D4DEE18312646
F018332748F118362A4BF218362A4BF4183B2F4FF5183A2F4FF6183C304FF8193B2F4FF9183B2F4FFB19382D4DFC18392D4DFD18372C4CFF18392D4E
00196450880219655189031A66528905195B487F061A5D4A800719624E85091A5F4C820A1957447A0C1A5341760D1A5543780E1958457A101A59477B
111A5C497D121A59477A141A564477151A4F3E70171945346619194837681A1A4837681B1A4737681D194636651E1A463665201A413260211A413260
22193829562419362854251A372855261A372854281A3B2D582A1A3E2F592B1A3E30592C1A40325B2E1A3A2C542F1A362950311A403358321A4B3F5F
341A584873341A584873361A4E3D6E371A49386A391A4130633A1A4735693C1A523F743D194B396D3F19624F8040195A477B421A6A58874319554278
441A6B5988461A59467D471A5C4880491A705E8B4A19614E834C196654854D1A5B477F4E195F4C81501A634F85511A55417A531A523E76541A523F77
561A604C8357196A5887581978688E5A1974638C5B1A74638D5C1A74638D5E1A73628C5F1A76658E611973628A631A624F8264196A5886661A443168
661A44316868194E3C70691A503D746B1A5A477C6C1A624F816E1A5441776F1A463469701A453368721A4B396E731A4C396E751A695982761A614F7D
7819453467791A6E5F837B195F4F797C196050797D195948757F194837688019483767821A483768831A3E2E5E841A3E2D5D861A3F2F5E871A423261
891A4636648A194737648B1A4A39678D1A4434618F1A42335E90193C2D57911A3E2F5A921A382A53941A31234C951A2C1F47971A2B1F45981A2E2147
9A19291E3F9B1A3024479D1A251A3A9E1A271D3B9F1A261C3AA11A291F3DA31A473F50A41942394EA51A3D344BA71A3C334BA8193F364CAA1A372C48
AB1A392F49AD1A3C324BAE1A3B314AAF1A3B314AB11A3D344CB21A382E49B41A392F49B519382E49B6193B314BB81A3C334BB919372D49BA1A382D49
BC19453C50BD1A443B4FBF1A41384EC11A473F51C21A494152C41A3B304BC41A3B304BC61A302544C71A241A39C91A1D1432CA1A1C1231CB1A281E3D
CD1A2C2141CF19302545D019302545D21A342949D21A342949D41A322747D619312646D71A392E4ED91A302546DA19302546DB1A382C4DDD1A35294A
DE19352A4AE019392E4EE11A372C4CE31A35294AE41A372B4CE519372B4CE719372B4CE819392D4EEA193D3250EB1A342949EC1A312646EE19322748
F01A372B4CF11A3A2F4FF2193A2F4FF4193A2F4FF51A3E3351F71A3A2F4FF8193B2F4FF91A3B304FFB1A382C4DFC19382C4DFE1A352A4AFF1A322747
001B66528A021B604C84031B655189041B655289061B645087071B5B487F091B5D4A800A1B5F4C820C1B58457B0D1B5441770F1B574479101B59467B
111B59477B131B59477B141B59477A151B564478171B4D3C6E181B4A3A6B1A1B4837681B1B4837681C1B4837681E1B4636651F1B463665211B413260
221B413260241B372856251B352653261B372855281B392B562A1B41325D2B1B3E305A2C1B3E30592E1B3A2D552F1B392C54301B372A51321B5A4B73
341B5B4A78351B4E3C6F371B513F73371B513F73391B5643793B1B57447A3C1B5A467D3D1B57437A3F1B675486401B675587421B665387431B695688
441B5E4A81461B6C5A8B471B5E4A82481B6552864A1B57437B4C1B6E5B8C4D1B7664904E1B695589501B56427B521B503C75531B533F79541B4F3C75
551B523E76571B73618E591B8475965A1B76648F5B1B73628E5D1B7969915E1B74638E601B76658F611B73618D621B715F8C631B634F85651B46336A
671B4B386F681B4B386F691B48356C6B1B4C39706C1B5340776E1B503D736F1B4D3A71701B463469721B5F4C7E731B62517F751B463469761B4E3C71
781B513E72791B4C3A6E7B1B402E627C1B3C2B5E7D1B3E2D5F7E1B3E2D60801B3A2A5C811B3C2B5D831B3B2B5C841B39295A861B352555871B362655
891B4837668A1B4F3E6D8B1B4B3B698D1B4736648E1B3F2F5C901B3F305C911B43335F931B352751941B33254E951B30224C971B2D2048991B30234A
9A1B34274D9C1B382B4F9C1B382B4F9E1B271C3D9F1B2E2342A11B281E3CA31B443C4FA41B433B4EA51B3C324BA71B392F49A81B39304AAA1B372D48
AB1B3C324BAC1B3E354CAE1B42394EB01B3D344BB11B3B324BB21B392F49B31B372D49B51B3C334BB61B392E49B81B3F364DBA1B3C324BBA1B3C324B
BC1B3A304ABD1B3E344CBF1B40364DC01B41384EC21B463D51C31B433A4FC41B453C50C61C40374EC71B352A48C91B2E2343CA1B241A39CC1B211736
CD1B302544CE1B302645D01B302546D11B332848D31B322748D41B312646D61B392D4ED71B392D4ED81B312546DA1B382C4DDB1B352A4BDD1B35294A
DE1B382C4DE01B382C4CE11B382C4DE21B35294AE41B382C4DE51B372B4CE71B3B304FE81B3D3250EA1C312646EB1B312646ED1B35294AEE1B352A4A
EF1B372B4CF11B3A2F4FF21B3A2F4FF41B3E3350F51B3C304FF61B3A2F4FF81B3A2E4FF91B372C4CFA1B382C4DFC1B362B4BFE1B332748FF1B35294A
001C68548C021D69558C031D645088041D614D85061C645088071D655188091D624F860A1D5B487E0C1D614E840D1D5E4B810E1C544277101D534176
111D574479131D58467A141C59477B151D5A487C171C503E71191D4D3C6E191C4B3A6C1B1C4837681C1C4837681E1D4837681F1D473767211D453565
221D433362241D3F305E251D372956271D332552281C3729552A1D382A552B1C42335E2C1D41335D2E1D3E305A2F1C3D2F57301D695A7F321D594779
341D574479341C4F3D71361D5D4A7F371C4D3A70391C4D3A713B1C523F763C1C604D823D1C604C823F1C6D5B8B401D6D5A8C411D796792431D68548A
441C675389451D624E85471D58447E491C503C764A1C6C598B4B1C8373974C1C7B6A944E1D715E90501C5E4A84511C67538A521C533F79541D665289
551D776593571D7A6894581D8574995A1D7E6D955B1D7967935D1C715E8D5E1D7E6D955F1D796893611C5D4981631C5B4780631D503C75651C3D2B63
661D46336C681C4D3A726A1D47346C6B1D4230686C1C4532696E1D4432696F1D3C2A61711C46336A721D453269731C3B295F741D56437A761C4C3A6F
771D5B477E791D4A376D7B1D3322567C1C412F637E1D38275B7F1D3F2D61801D402F62811C443265831D2E1E50841C3B2B5C861D433264871C3B2A5B
891C4635658A1C4A39698B1D4534658D1C4838678E1D40305F901D3F2F5D911C3A2B57921D3B2B58941D342551961D2F204B971C2A1D46981D31234D
9A1D3628519B1C3F31589D1D30234A9E1C2D2145A01C271C3DA11D35294CA31C3D344BA41D3C324BA51D3C334BA71C3C324BA81C3E344CAA1D3B314A
AB1D3F354CAD1C3D344BAD1C3D344BAF1C3F354CB01C40374DB21D42394EB31C41384DB51D392F49B71D392E49B71C3C334BB91D3C334BBB1C3C324B
BC1D3D334BBE1C3A304BBF1C3C324BC01D3A304BC21C3E344DC31D3C324BC51C40374EC61D42394FC71C3F364EC91D40364ECA1C322746CC1C271D3C
CD1C211736CF1C332848D01C342949D11D34294AD31D332748D51D3A2E4ED61C392E4ED71D312646D91C382C4DDA1C362A4BDC1C34294ADC1C34294A
DE1C3C3050E01C382C4DE11C35294AE31D372B4CE41C372B4CE51C392E4EE71C3D3150E91D312546EA1D332748EB1C322748ED1C35294AEE1D3B304F
F01D3B2F4FF01D3B2F4FF21D3D3250F31D3B2F4FF51D3B304FF61C3B304FF81D392E4EF91D382D4DFA1C392D4EFC1D332848FE1C352A4AFF1C352A4A
001E65518A021E68548C031E69558C051E614E86061E614D85071D655188081E6652890A1E634F860C1E5E4A810D1E624E850E1E5F4C82101E564379
111E524075121E574479141E58457A151E5C497D161E5B497D181E5846791A1E4D3C6E1B1E4B3A6C1C1D4837681E1E483768201E473767201E473767
221E453565241E423261251E3E2F5D261E372856281E342552291E3829552B1E382A552C1E3F305B2D1E40315C2F1E685880301E5D4B7C321E534176
331E604D82351E74648D361E5C487F371E6B5989391E69558A3A1E5E4A833C1E6C588C3D1E715F8F3F1E817097411E7B6A95421E644F88431E5A4580
441E54407B461E67528A471E786693491E8170994A1E8372994B1E7967954D1E7E6D974E1E796795501E786594511E796795531D534077541E7A6795
551E817099571E827199591E8B7C9D5A1E84749A5B1E7E6C965C1E7F6D975E1E7765935F1E837399611E644F89631E422F69641E422F69651E513D77
671E59457F681E4C39726A1E49366F6B1E4A376F6D1E4A37706E1E36245C6F1E3F2C64711E4B376F721E503D75741E4A376F741E4A376F771E4E3B72
781E48356C791E4230667B1E29184D7C1D301F537D1E2D1C517F1E2D1C50801E2F1F53811E312054831E261749851E291A4C861E322154871E433264
891E4534668A1E4433648C1E402F608D1E3D2D5D8F1E413160901E382958911E342453931E372855941E31224F951E2D1E4B971E2F214C991E32234E
9A1E30224C9B1E3D2E589C1E32244D9E1E2C1F479F1E2C1F45A11E362A4EA31E483E57A41E423852A51E3D334CA71E3E354CA81E3D344BA91E3E354C
AB1E3E354CAC1E3E354CAE1E3C324BAF1E42394EB11E3E344BB21E3C334BB41E3A314AB51E392F49B61E382E49B81E3B314AB91E3E354CBA1E3C334B
BC1E3B314ABD1E3A304ABF1E392E4AC01E3D334CC21E372C49C31E392F4AC41E3A304BC61E42394FC71E41384EC91E3E344DCA1D332946CC1E3B314C
CD1E3A2F4CCE1E423950D01E261B3BD21E322747D31E382C4DD41E3A2E4ED61E312646D71E372B4CD91E362A4BDA1E342949DB1E362A4BDD1E382D4D
DE1E382C4DE01E372B4CE11E382C4DE21E372B4CE41E3B304FE51E3C3150E61E382C4DE81E302546EA1E362A4BEB1D352A4BED1E3B304FEE1E3A2E4F
EF1E3B304FF11E3C3150F21E3B2F4FF31E3C304FF51E382D4DF61E382C4DF81E372C4CF91E352A4AFA1E322747FD1E382C4DFE1E3A2E4EFF1E382C4D
001F746293011F69548D031F68538C042067538C052069558C071F604C8409206652890A1F6551880B1F6350870D1F5B487F0E1F624E8510205F4C82
111F564379131F564378141F5A477C161F5B487D171F5C497D181F58467A1A1F513F721B1F4D3C6E1C1F4B3A6C1D1F4635671F1F4837682120483768
231F4535652320453565251F4232612620433361281F3628552A1F3729552B20392B572C205342722D206B5B852F206B5988311F58457B3220685588
331F675487352067538936206A568C371F6A568B391F614D853A1F634E883C1F7664933D1F806F983F1F766493401F746193411F725F91431F5A4581
441F614D86461F725E92471F7F6D99491F84739B4A1F7B69974C2082709B4D1F7E6C984E1F7C69974F20796697521F77649553207F6D9A541F6B578E
552084729C571F7C6997591F8C7C9F5A1F8C7C9E5B1F7C6A975D1F7663935E207461935F1F7E6D97611F68548C6320533E7A641F5A4580651F4E3A74
671F523E78681F47346E691F46336C6A1F45326C6C20412E676E1F4330696F1F45326B70204C3972721F47346C73204A3770752048356E761F4D3971
78203D2B63792037255C7B1F2D1C527C20311F567D1F2C1C517E1F27164B802027164B811F28184C831F26164A842029194D861F322154881F463568
892049376B8A204534678C1F3B2A5C8D1F3F2E5F8E1F433263901F372757911F332353921F2F204E94202F204E961F291B479720231542981F2F214D
9A1F382A559B2043335F9D2030224C9E203628529F203A2B55A12047395FA320574D65A420514660A51F443955A71F3D344CA81F3F364CAA1F3E354C
AB203D334BAC203C324BAE1F392F49AF1F3B324AB120382D49B21F382E49B4203F364CB520382E49B61F3C334BB81F3F354CBA1F3E344CBA2040364D
BC1F392F49BE1F392E49BF20382E49C01F3D334CC11F3A304AC320392F4AC5203C324BC6203B314BC81F3E344DC91F40374ECA1F3F364ECB1F3C324C
CD1F362C49CE1F3E344DD0203E344ED11F261C3BD31F392D4ED520362B4BD520362B4BD72035294AD920352A4ADA1F352A4ADB1F3B304FDD20352A4A
DE20372B4CDF1F372B4CE11F372B4CE31F3B304FE41F3C3150E61F332848E71F312546E81F332848E91F352A4BEB1F392E4EED1F3A2F4FEE203E3351
EF1F3E3351F11F3B2F4FF21F3B304FF420392D4EF51F382C4DF720332848F81F342949FA1F352A4AFA1F352A4AFC1F382D4DFE1F372B4CFF1F382C4D
00215C498201217A689603216C588F052166528B062168548C072169558C0921614D850A216450880C216451880D205B487F0E215E4A8110215C497F
11215F4C82132157457A14205543781620574579172157457918215A477C1A205846791B215845791D214D3C6E1E214B3A6C1F214635672120483768
222148376824214535652521453565272143336228213B2C5A2A214030602B215342742C217161892E206553832F215F4C8230215A467E322169558B
33206D5A8C352175629236217B6996372176639439217561943B217B69973C217D6A983E217C69983E217C699840207A6897412175619543217B6898
44217B679846207F6D9A47207F6D9A49218C7CA14A21907FA34C2082709B4D2186749E4E2074609450207B689851219080A352218E7EA2542186749E
5620806E9A572186749E582086749D5A2088779D5C21806D9A5C207966965E217B68985F217E6C996120715D9163217866956320533E7A65204D3974
6621503C77682145326D69213E2B656B203A28616C2134225C6E2146326C6F2149367070204C39727220423068742144316A7521422F68762148356E
78203D2B63792136245C7A2135235B7C20311F567D2028174D7E2027174C802128174D81212C1C51832128174C842029194D86213F2D62882149376C
892149376C8A21402F638C214534678D21402E618E2137265890212F1F509221352556932134255594202F204E962131225197212D1E4C9921362755
99213627559C2141325E9D213829559E213425509F2140305BA121483A61A321564B66A421534763A5214D415FA6214A3E5CA820433951AA21433A4F
AB213F364CAC213B324AAE20382D49AF21382E49B120382D49B221362C48B3213C334BB521392F49B6212E2341B8213A304AB92040374DBB213B314A
BC203A304ABD20392E49BF213C324BC1203E354CC2213D334BC320392F4AC5203C324BC6213D334CC8213A304BC9213A304BCB213C324CCB213C324C
CD21443B50CE21392F4BD02140364FD12141374FD320281E3DD4212A203FD521332748D721362B4BD9213B304FDA21392D4EDC21352A4ADD20352A4A
DE21382C4DDF20382C4DE1213B304FE321372C4CE420372C4CE621322748E721362A4BE820352A4BEA213B2F4FEB213A2F4FED213E3350EE213C304F
EF213B2F4FF1203B304FF221372C4CF421382D4DF521362B4BF721332848F721332848F921382C4CFA213A2E4FFD21392E4EFE213A2F4FFF203B2F4F
00225A4780012256437C02226F5C9004237B6997062265518A072268548C082368538C0A22624E860B22614E850D236551890E226450871023634F86
11225C497F1222604D83142258467B1522544176172257457A182257457A192358467A1B235B497D1C225745791E224D3C6E1F224B3A6C2123463667
2222483768232248376825224535652722433362282243346229224D3C6C2B226E5C892C226C5A8A2D226653872F226D5A8D30237663933222715D90
332274619335226E599037227562953822725E9339227561953A2386749F3C237F6C9C3E227E6B9A3F227F6C9B40227D6A9A42228977A043228977A0
442287759F4623907FA547229585A749229989A84A229382A54B229484A64D229889A84E229686A74F228F7EA351238977A252229A8BA954238F7EA4
5522816E9C572286749F58227F6C9B59228876A05C227560965C227560965E22705B9360227F6C9A6122816F9B622289789F6423715C93652255407C
67224C387468224D387469224C38736B22321F5A6C2233215B6E2236235E6F2239266071223C296372223B296273223B2862752234225B762233215A
782237255E792237255D7A2338265F7C223E2C647D233220587F222E1D5480233321598122311F5683222A194F84223423588622402E648822433166
89223F2D628A223F2D628C224433678D2337265A8F2239285B902241306291223E2D5F932336265895223525559622362656972231215198223B2B5A
9A234837679B223D2D5B9C224434629F223D2E5AA023443461A122493A63A2225A4E6BA422574B67A522534764A722473A5CA822483C5BA922483C59
AB22413651AC233F3452AE223C324BAF223B324AB0223C334BB223392F49B322382E49B522322745B6222E2342B8223C324BB922372D48BA22322745
BC222E2441BD22392F49BF22332845C0223B314AC2223F354CC3223F354CC4223B314BC62241384EC7233B314BC922382E4ACA223B314BCC233F354D
CE2240374ECF2240364ED02341384FD12241374FD3223C324DD422221837D522261C3BD722352A4AD8223B2F4FDA2335294ADB23372B4CDC22372B4C
DF223A2F4FE0223B304FE1223C3150E322322747E422312647E522322748E622362A4BE8223A2F4FE9233A2F4FEB223D3250ED223B2F4FEE223B304F
F022392D4DF122382C4DF222392E4EF423332848F523352A4AF622342949F822382C4DF923372C4CFA22362B4BFC223A2F4FFD223D3150FF22392D4D
002482719C01235E4A83032457447D05237B699706247B699707246C588F082368538C0A2469558C0B2469558C0C246450880E246552890F23655188
11246350871323614E841424624F8516245B487E17245543781823574479192358467A1B2459477B1D2459477B1E235341741F2453417420234B3A6C
222348376823234837682524483768272346366528245542782A235441772B235A477E2C24634F872E247460932F2476639430237663933224776396
3424705B9435237662953624756197382375609639237B68993A24826F9E3C237F6C9C3D248B79A33F2385739F4023816E9D41238C7AA243238B79A2
44248C7AA44623907FA547238C7AA349248876A24A248A78A34B248673A14D2384729F4E2383709F50248875A251248A78A353238673A0542483709F
552383709E5724816D9E58248E7DA45A23826F9D5B247E6A9C5D24705A945E236E5893602379659861247D699B63247D6A9B6423715C936524533E7B
67244935726824574280692355407C6B233F2C676C233825606E232E1C566F232F1C57702439266172242E1C57742336245E742336245E76232E1C55
77243C29647923311F587B242E1D567C233A27607D233220587F243B296180243C2961822329184E83243D2A628523402E6586243A285F87243D2B62
8923412F658A243D2C618C233A295D8D2438275B8F2338285B902338275A9123362558922337265994242D1D4F952432225397233B2B5B9824453465
9A243C2C5C9B243B2B5B9D244232609E2441315FA0244F3F6AA1234E3F67A22356486BA42456496BA523594D69A623544866A8244E4162AA244A3E5E
AB24463A5AAD233D334EAE243D324FB0243C324BB12440374DB2243B324AB424302543B524302644B623312644B8243A314AB9243D344BBB233E354C
BC24382E49BD23392E49BF243A304AC123312744C1243F364CC3233D334BC5233B314BC6233B314BC8243B324BC924433A4FCA243C324BCC233F354D
CD243C324CCE243F364DD0243B314CD1243B314CD224382E4BD42440364FD624261B3AD7242D2241D924352A4ADA24372B4CDB24382C4DDD243B2F4F
DE243B304FDF243C304FE124312646E224322747E424352A4AE623362B4BE7243A2E4FE9243E3351EA243C3150EB243B2F4FEC243B304FEE233B304F
EF23382D4DF023382C4DF224332848F323342949F524372B4CF623352A4AF824372C4CF923372C4CFA23382D4DFC243A2F4FFD24382C4CFF243E3351
00257F6E9B022582719C03257C6A9804255B488106256E5B9007257A689608257360930A2566518A0C2569558C0D256450890E25614D850F25645088
1125645088122564508714255A477E1525614D8417255C497F18255643791A255744791B2559477B1C2559477B1E2559477B1F2558467921254E3D70
22254B3A6C2425483768252548376826254E3C70282556437A29254E3B732A254B38712C256D598F2E257A68972F257865973025735F953125786498
342575619735257F6C9D372583709F382583709F392583709F3A257D699D3C259281A73E259787AA3F258C7AA540258977A342258976A343258E7CA6
44259888AB46259180A847258A77A449258F7DA64A258E7BA64B25826EA04D25836FA04E258875A350258D7BA551258F7DA653258A78A454258977A3
55258875A257259281A758259685A95A258370A05B2579649A5C25745E985E256D57935F2577629961257D699C62257F6C9D6425543E7D6525523D7B
662548347268254E39776A25523D7A6B2556417E6C25513C796E253F2B676F253C2865712534225D72252C1A5573252B1954752533205B77252E1C57
78252F1D5779252D1B557A252F1D577C2533215A7E252D1C557F2533215981252F1D55822528174F832533215984253F2D6586253A285F8725402E65
89253E2C638A253321588C253F2D638D253A285E8F25342358902531205591253D2B60932533235694252A1A4D9525352557972548366998254D3B6D
9A254231629B25402F609D253E2E5E9F25493867A0255D4F73A125645776A2255E5072A425594B6EA525524469A6254C3E66A825524566AA254A3D60
AB254A3D5EAC2544375AAE25433756AF25443954B125433A4EB225392F49B425342946B525393049B625332946B8253A304AB9253C334BBB25382E49
BC253C334BBE253C334BBF253A314AC0253E354CC2253E354CC3253E354CC4252F2542C6253B314AC8253A304AC8253A304ACA2540364DCC253F364D
CD253B314BCE253B314BD0253B314CD2253C324CD3253F354ED42541374FD6253E344DD725251B3AD925392D4DDA25372C4CDB25372C4CDD253B304F
DE253B304FDF25352A4AE125322748E225342849E425372C4CE5253B304FE7253B304FE8253E3351EA253B2F4FEB253B304FEC253A2F4FEE25392D4E
EF25392D4EF125322747F225332849F425372C4CF5253A2F4FF725382C4DF8253A2F4FF9253D3250FB25382C4DFC25392D4DFE253D3250FF253C3150
00267F6D9B0126816F9C032681709C04267C6A98062655427B072665518A09267B6A970A277B6A970B276B578E0D2767538C0E2666528A1027634F88
1126655189132664508814265E4A8115265A477D17275C497F18265D4A8019275C497F1B275340751D2659467B1E2758467A202658467A202759477B
23264B3A6C2426483769252753407826265441782827533F792A276E5A912B277B68992C277B689A2D267B68992F266C569230267864983227654F8C
3327806C9E35278673A236278571A238268774A239268875A33A268B79A43C27806CA03D268A77A43F268471A240267F6A9F41267B669D4326836FA1
45278B77A646268C7AA648278773A44926826EA14A268B78A54C268672A34D268A77A54E269280A95027A393B25127A394B253279D8DAF54269280A8
55279583AB57279583AA58279A89AD5A278D7BA65B2677619A5D2778639B5E26826E9F602660498961276F599563264E397864275D47876526513C7B
672645306E68275B458469265943826B2644306D6C273C28666D2733205D6F2634215E712738256172262F1C5873262C1A55752733205C76272E1B57
7827301E5979262E1C577B27432F6B7C27402D687D273B28637E2637245E8026322059822629185083262B1A52842638255E8626433068882638265E
892635235A8A2736245C8C2736245B8D273A285F8F273E2C629026342358922638275B93273D2B60942631205496273C2B5F972749376B992749376A
9A273D2C5F9C264433649D275846759E27554473A0265A4A73A1275C4C74A2265E4F73A4275B4D72A52758496FA72643335FA82753456AA9274C3D65
AB274E4064AD274E4162AE2645395AAF264A3F5AB1263F3450B226312645B326322745B5272D2240B6272F2442B8263A3049B9263C324ABB273C324B
BC26372D48BE273B314ABF263D344BC0273B314AC2263F364DC32641384DC4263A3049C627332845C8263F354CC8263F354CCA263B314BCC273A304A
CD27392F4ACE27382E4AD026372C49D1263C324CD3273E344DD427392E4BD626423850D727423950D92640364FDA273F354FDB263A2F4FDD263B304F
DE26352A4AE026332748E12735294AE22635294AE4273A2F4FE5273C3150E7263E3351E8273B2F4FEA27382D4DEB27382C4DEC26372C4CEE27342949
EF26352A4AF12634294AF22635294AF426392E4EF527392E4EF7273D3250F8263D3250F927372C4CFB273E3350FC263E3351FE263B2F4FFF27413752
0028816F9D0128806D9C03287F6D9B0428806E9C0628816F9B07287B6997092856427C0A286E5A8F0B287A68960C287360920E2866528B0F2768548B
11286450881228614D851428665289152865518817285C49801928604D831A285D4A801B2857457A1D285543781E285A477C20285C497E212859477B
222859477A24285F4B8325285F4B852728533F7A282856417D2928735F942B287B679A2C287661982E28705A962F2879659B30286D589332288471A1
34278571A13428755F9A36288B78A638288D7AA739288672A43A287D689F3C28826DA23D288672A43F27836EA241288470A441288470A443278A77A6
44288E7BA946288B78A747288B77A749287F6AA14A28816BA24C288E7BA94D288F7CA94E288C79A750289D8CB05127A394B252289D8DB05428A090B1
56279382AA56289A89AE59288773A45A288A77A65B288672A35D287C669E5E288E7CA75F276D569561288C7AA66228917FA864286F589765285B4484
6727523D7C68285640806928513B7A6B28432E6D6C283A26646E27321F5C7028412D6A7128412D6A7228412C6A742856407E75285A44827628523D7A
772856417E7928503C787A273E2B667C283E2B667D283926617F283C2963802834215C822733205A832837245E852834225B86282C1A53872835235B
89283E2B648A283F2D658B283F2C648D28402E658E283E2C639028433067912837255B932838275C9428352358952736255997284B396E9828544275
9A283C2B5E9B284634679D285746769E28564575A02867597CA1285B4B75A328584872A428584871A528584870A728594B70A82853446CAA28504168
AB284F4066AD28534766AE284F4263AF28493C5FB028413459B2283D3154B428312646B528362B47B628392F49B8283A304AB9283D334BBA28382E49
BC283B314ABD28392F49BF283B314AC0283D344BC1283C324BC328342A46C5283C334BC6283F364CC728312644C9283D334BCA283F364CCB283E354C
CD2842394ECE283D344CD028382D49D1283E344CD3283B314BD428392F4BD528372C4AD7283E344DD82841384FDA273F354FDB28413750DD28312646
DE28332748E028352A4AE128392E4EE2283B2F4FE4283D3250E6283B2F4FE7283B304FE8283B304FEA28382C4DEB28392E4EEC28362B4BEE28332848
EF28342949F1283A2E4EF228372C4CF4283A2F4FF5283D3250F6283E3350F8283A2E4EF9283E3351FB283C304FFC283C3150FD28423753FF28403552
0029806D9D0229806E9D03297E6B9B042A7F6D9C0629816F9C072982719C092A83729C0A2955417B0C297B69970D297968960E2969558D102A65518A
112A67538C1329614D86142A624E86152A624E86172963508718295D4A811A29624E851B295E4B811D2A5B487D1E295543781F2959467B21295C497D
2229513F74242A5C488325294E3A75272A6B5590282A745F9829297864982B297D699C2C29745F992E298471A12F296F5996302A826DA2322976609B
3429836FA235298A76A636298C79A73829826DA23929826DA23A2A8A76A73C2A8874A73D2A8671A63F29836EA4402A8A75A841298772A643298A76A7
44298D79A94629917EAB472A8570A64829846FA44A29806BA34B29846FA44D298A76A74E2A8974A750298F7BA9512A9C8AB0532A8A76A854298B77A7
55298E7AA957298B78A7582A8873A65A298A77A65B2A826DA35C29836EA35E2A8975A660298976A561298E7BA7632A543E7F6429715B976529533D7E
662A503A7B68294F3A7A69294934746B2A44306F6C293723626E29402C6A6F29493473702A533E7D72294F3A7973295C46857529614B8A76295C4684
772A584281792A5A44827A2A4F3A787C293A26627E2A3A27637F2A33205B802933205B81292E1C56832A3E2B66842A34225C862933215A872A34225C
892947346D8A2946336C8B2947346D8D294331698F294330689029433168912949366D93292E1D53942A2E1D53952934235897294331669829513E73
9A29503D729B2A48366B9D2A5543769F2A62517CA02A66577EA12966567CA3295B4B75A429584873A529574771A62952426EA82952436DAA2957496D
AB2A55466CAC2A4C3C67AE294F4165AF2A4A3C63B1293C2E55B229392B51B32936294DB529413652B6293A304BB829382E49B92A382E49BB29312643
BC2A3B314ABD293A3049BF293D334BC0293E344CC2293B314AC329362B47C52A352B47C6293B314AC7293F354CC929332845CB293F354CCC2A312744
CD293D344CCF2941384ED02A3C324BD1293A304BD3293E344DD4293B314BD62A3A304BD7293F354ED82940364EDA293A2F4CDC2A463D52DC29443A52
DE29362A4BE0293A2E4EE1293B2F4FE2293A2F4FE4293D3250E6293C304FE7293B304FE829372C4CEA2A352A4AEB2A322748EC29322747EE2A382D4D
F029392E4EF129372C4CF229382D4DF4293D3250F52A372C4CF629372B4CF82A3C3150F9293C3150FB2A433853FC29413652FE29413652FF29423753
002B7A679B012A7F6D9D032B806D9D042B826F9E062B7D6B9B072B7F6D9B092A83729C0A2B816F9B0C2B5D4A820D2A7764940E2A7C6A97102B715E92
112A67538C122A68548C142B68548C152A624E86172B655189192B6450871A2B5E4A811B2B5A477D1C2A5F4C821E2B5B487E1F2A554378212B59467F
222B5F4A85242B594581252B4D3976262B5C4684282B77629B292A7B679C2B2B77629A2D2B7C669F2D2B7C669F2F2A8672A3302A826DA2322B7B65A0
342B7D67A1352A8470A4362B836DA4372B806AA3392B826CA43B2A8772A63C2B8975A83D2B8975A83E2B8B76A9402A8A75A8412B8772A7432B8771A7
442B8C77AA462B836DA6482B8872A8492A8E7BAA4A2B78609F4B2B725A9C4D2B8772A74F2B826CA5502B907CAB512B9C8AB2522B9E8CB2542B8873A7
562B846EA5572B8570A6582B8772A7592B816BA45B2B846FA55D2B8A75A75E2B8874A6602B5D4688612B584183632B553F80642B533D7E652A4D3778
662B473172682B664E906A2B5741826B2B513B7C6D2B4933736E2B5842826F2B5E4788702B624B8B722A624B8B742B574180752B584282762B5D4786
772B5D4786792B5F49887B2B44306D7C2B412D6A7E2B2D1A567F2B382561802A2E1B57822A34225D832B3B2863852A38255F862B44306B882B4F3B76
882A4935708A2B533F798C2B4A37708D2B4F3B748E2B55417B8F2B544079912B3B2961932B38265D942B2C1B51962B322057972B312056982A3E2C61
9A2B523F749B2A48366B9C2B4D3B709E2B6B5B82A02B66567FA12A60507AA22B5E4D79A42B605079A62A5A4A73A72B635478A82B5B4C74AA2B5E4F73
AB2B5D4F72AC2B52436BAE2B443560AF2B473863B02B43345EB22B3C2E56B32B4F4361B52B453859B72A322646B82B403550B92B3B314BBB2B3B314A
BC2B3C324ABD2B362C48BF2A3F364CC02B40384DC12A3F364CC32A382E49C42B382D49C62B372D48C72B322744C92B3D334BCA2B41384ECC2B2D2340
CD2B2D2240CE2A3A304AD02B382D49D12B3B314BD22B3C324BD52A3B314BD62B3F364ED82B3C324CD82B3C324CDA2B41384FDC2B3E334EDD2B4B4255
DE2B423851E02B3B2F4FE12B3E3351E32B3A2F4FE42B3B304FE52B392D4EE62A3A2F4FE82B372B4CE92B342949EB2B352A4AEC2A352A4AEE2B382C4D
F02B3B2F4FF12B3D3250F22A3B2F4FF42B3B2F4FF52B3E3351F62B3D3150F82B3D3250F92B413652FB2B403652FC2B423752FD2B453B54FF2A473D55
002C7B679C022C7E6A9D032C806D9D042C7F6D9D062C806E9D072C7F6D9C082C7D6B9B0A2C7F6D9B0B2C82709C0D2C65528A0E2C55427C0F2C635088
112C786695132C66518A142C68548C152C69558C172C614D85182C655189192C6652891B2D6551881C2C5A477E1E2C5F4C821F2C5C497F202C604C85
222C5D4884242C4D3976252D6A5493262C715B97282C7C679E292C7B659E2B2C6B55932C2D826CA32E2D816BA32F2C8570A5302C826DA3322C7B65A1
332C7F69A3352C8570A6362C846EA6382C7F69A3392C8974A83A2C8873A83C2C8772A83D2C8C78AA3F2C8771A8402C856FA7412C8771A8432C8974A9
442C8974A9462C8771A8482D8D78AC492C7D66A34A2C6A52964C2C624A8E4D2C6F579B4F2C8670A8502C8974A9512C937FAE532D917DAD542C9885B0
562C8670A7572C816BA5582C7D66A25A2D8670A75C2C8B76A95C2C8B76A95E2C624A8D602C5A4386612C543D80632C503A7B642D4F397B652C463172
672C503A7B682C5F488A692D523C7E6B2C5D46876C2C4E38796E2C5A43846F2C695293702C624B8C722C594383742C5B4585752D533E7E762C584282
772C5D4786792D4732717A2C44306E7C2C45316F7D2C34215E7F2C321F5C802C3B2764822C3A2663832C3E2B67852D4C3774862C402C68872C402C67
892C67538A8A2D7663938B2C7360918D2C634E888F2C544079902C513D76922C3C2962922C3C2962942C38265E962D34235A972C2D1C52992C3C2A60
9A2C4E3B719B2C523F759C2C4533689E2D726287A02C6A5A82A12C685880A32C62527CA42C61507AA62C64557BA72C5F4F77A82C5D4E76A92C615277
AB2C615375AC2D645677AE2C483865AF2C483864B12C3D2E58B22C3C2D57B42C4C3E61B52D3E3058B62C302349B82C35294CB92C3E3250BB2C393049
BC2D2B213EBE2C241A37BF2C241A38C02D251B39C12C2F2543C32C2E2341C42C2F2542C62C382E48C72C372D48C92C42394ECA2C3C324BCB2C3E344C
CD2C332846CE2C362C48D02C3D344CD12C3A304AD32C3D344CD52C3E354DD62C40364ED72C3E344DD82C3E344DDA2C433A50DB2C453C51DD2C4B4355
DE2C433A51E02D413751E12C3C3150E32C3B304FE42C382D4DE52C382C4DE72C362B4BE82C332848EA2C342849EB2C372C4CEC2C3A2F4FEE2C382C4D
EF2C3B2F4FF12C3B304FF22C372C4CF42C3E3350F52D3D3250F72D403652F82C423853F92C403652FB2C433953FD2C494056FE2C483E56FF2D473D55
002D806D9F012E826FA0032D7A679B042D7F6C9D062E806D9D072E7F6D9D082E806E9D0A2E7F6C9C0C2D82709C0D2E806F9C0E2E82709C0F2D5B4781
112E56427C122D7C6B97142D65518A152E66528B172E68548C182E67538B1A2E624E861B2E6551891C2E6451881E2D5B487F202E5E4986212E604B88
232E675190242D644E8D252E68528F272D806BA0272E806BA1292E79629F2B2D816CA32C2E836EA52D2E846EA62F2E7E68A3312D7E68A3322D846FA6
332E8872A9352D8974A9362E8771A9382D826BA6392E8C76AB3B2E846DA83C2E856EA83E2D856FA83E2E9480B0402E856EA8412D8670A8432D846EA8
452D937FAF452E866FA9472E7F68A6492D816AA64A2D765EA14B2E6F569B4D2E775EA14E2E816AA6502E8A74AB512D8E79AC532E826BA7542D836DA6
562D856FA7572D8670A8592D7E68A45A2E856FA75B2D846EA65D2E7B64A25E2E7E67A35F2D594285612E483274622D4C3678642E493376652E3E296B
672E483274682D503A7C692D523C7E6B2D5F488A6D2D513B7C6E2E5F488A6F2E6E5797712E6C5496722E654E8F742E5F4889752D533E7E762D553F7F
782D503B7A7A2E4B36757A2D4A35747C2E2E1B597E2D2C1A577F2E34205E802D2E1B58822E4C3775832D55407D852E6B568F862D46326F872E7C6998
882E7F6D9A8A2E7460938C2D6550898D2D6550898F2E756292902E6B578C922E533F79932D443169952E45326B952D37255C972E36255C982D342359
9A2D49376D9B2E4D3A719D2D4A376D9F2D6E5E85A02D706085A12E655481A32D6C5D82A32E6C5C83A52E6B5C81A62D64547CA82D625379AA2E695B7D
AB2D625477AC2E635578AE2E55466FAF2D493966B12E433460B22E473863B32E43335FB52D3E3058B62E43345CB82E413359B92D36294DBA2E3B2E52
BC2D2B213EBD2D211735BF2E211835C02E1C1330C22E211735C32E241A38C42E251B39C62E281D3BC72E2F2442C92D342A46CA2D3E344CCC2E3C324B
CD2E3C324BCE2E3C324BD02E382E49D12D40374DD32E3D344CD42E392F4AD62D392F4AD72D3E354DD92D41384FDA2E443B50DC2D463D51DD2D473F52
DE2E483F53E02E403650E12E3E3450E32E392D4EE42E382D4DE52D392D4EE72E352A4AE82D342849E92E3A2E4EEB2E372C4CEC2E3B2F4FEE2E3E3350
F02E3C314FF12D392D4DF22D3E3351F42D3B304FF52E413752F62D413652F82E433953F92D423752FB2D483F56FC2D483F56FE2E473D55FF2E443A53
002F816EA0012F816EA0032F816D9F042F7D699D052F7A669B072F7F6C9D082F806E9D0A2F826F9D0B2F806E9C0D2F7F6D9B0E2F806E9B102F84739D
112F6D5990132F624E86142F7B6997162F69548D172F66518A182F68548C1A2F6450881B2F604C841C2F6450881E2F5C47831F2F594481212F4E3977
222F5D4886232F6B5594252F8976A6272F826DA3282F6F5898292F826DA42B2F8A76A92C2F8671A72E2F806AA52F2F8873A9312F846EA7322F856FA8
332F8B76AB352F8F7AAD362F846EA8372F8C77AC392F8771AA3A2F8169A73B2F856EA93E2F8E78AE3F2F836DA9402F866FAA422F8B75AC432F8B75AC
442F8D77AD462F8670AA472F765DA1482F8E79AE4A2F826BA84B2F8169A74D2F765DA24E2F866FA9502F71589E522F775FA2532F745BA0542F6F569B
552F72599E572F8069A6592F7D66A45A2F816AA65B2F7F67A55D2F846DA75E2F826CA65F2F826CA6602F765E9E622F4D367A632F473174652F422C6F
672F513A7D682F543E806A2F533D7F6B2F5B44876C2F5E46896E2F664E916F2F654D90712F685193722F695294732F6C5496752F6B5495762F634C8D
782F493374792F442F6F7B2F3A25657C2F2E1A597E2F34205E7F2F362361802F3D2867822F5C4684832F654F8D842F7E6B9B862F83709D872F7F6D9B
892F7561958A2F715C928C2F6F5A908D2F68538C8E2F725E91902F68538C922F57427D922F57427D942F513D77952F49366F972F3A2860982F3A2860
9A2F3A28609C2F513D759D2F46336A9E2F513E749F2F6F5E88A12F6C5B85A22F6A5983A42F6E5E84A62F6A5B81A72F6A5A80A82F64547DA92F5A4977
AB2F605078AC2F5F5077AD2F605177AF2F5B4D73B02F4C3B69B22F42335FB32F453662B52F473862B62F473861B82F3D2F56B92F45375CBB2F453959
BC2F483D58BD2F322647BF2F251B39C02F251B39C12F221836C32F211835C52F2B213FC62F2D2240C82F342946C92F41384DCA2F392F49CC2F382E49
CD2F382D49CF2F3D334BD02F40374DD22F463E50D32F3F364DD42F3B314BD62F3A304BD72F392F4AD92F42394FDA2F433A4FDC2F473F52DD2F463E52
DE2F41374FE02F3F354FE12F413750E32F372C4CE42F342949E62F34294AE72F382C4DE82F3A2E4EE92F372B4CEB2F3A2F4FEC2F3D3250EE2F382C4C
EF2F3D3250F12F3C3150F22F3C3150F32F413752F52F403652F72F453B54F82F483F56F92F483F56FA2F473D55FC2F473D55FE2F443A54FF2F453B54
00308471A201318572A20330826EA00431816EA006307B679C07307A669B0930806D9D0A317F6C9D0B31806E9D0D307E6C9B0E307F6C9B103082709C
11317F6D9B12307A6897143057447D153074629317306A568E193068548C1A3069558C1B306450881D315A45821E305B46842031614B8B2131725C9A
2231715A9924308A76A72531755D9E2630715A9B28309380AD29318F7BAD2A318F7BAD2C31856FA92E318973AB2F318F7AAE3130856FA932318068A7
3431816AA835318B75AD3631947FB137308D78AE3931826AA93A318872AC3C318B74AD3D30907BAF3F318D77AF41318973AD42308E78AE43318D76AF
45319985B54630907BB047307E65A649308D77AE4A318972AD4C318169A84D317F66A74E308068A750317A61A551318169A853306F569C5431775EA3
55307960A35731745BA158307960A35A31846DA95C308670A95C31907BAF5E30856EA85F308B76AB61308670A762305B438764304933766530473174
673050397C6830553E816930563F836B305942856C3060498C6E30624B8E6F30614A8C70305A43857231644C8F73306B549675305B44867630563F81
7730503B7C79314D37787B303723627C313622627D3033205E7E3035216080304B36758130604A8983307F6C9D8430816D9D86307D6A9B8731776298
89306F5A938A317A66988C317662968D317763968E307A67969030725F929130604B8593315D478394304E3A759630412E679730412E67983035235C
993038265E9B3047346C9C314F3B749E3046346BA0306C5A86A1306A5985A230665583A4306B5A84A531645280A73161507EA830604F7CAA315F4E7B
AB315D4B79AC31584676AE30605177AF3166587AB130463664B2314A3968B430473763B531433460B631453561B8303C2E56BA304C3F60BB30514661
BC30433758BE30322648BE31362A4EC130241A37C230261C3AC3312A203EC5302C2240C631281D3BC730322745C930372D48CB303E354CCC30362B48
CD30352B47CF3140374DD03042394ED13140374DD231382D49D43040374DD5313F364DD7303E354CD9303D334CDA303D334CDB3142394FDD30494153
DE31484052E0303B314DE1303B304DE230403650E430332848E530332849E7303A2E4EE830382C4CEA303B304FEB31372B4CED303A2F4EEE303E3351
EF303D3150F131423853F231403652F431453B54F530433953F631483F56F831463D55FA30463D55FB30463C55FC30443953FD31423752FF30403652
0032826FA20132816DA10331826EA00532816EA00632816EA007317D6A9D09327B689C0A317F6C9D0C32806D9D0C32806D9D0F317D6A9A10327E6B9B
11327F6D9B1232816F9C1431604C85163259467F1732604C8418327B69961A3268548C1B325A45811C3255407E1E32533E7D2032705A982132685192
23328975A9243271599B253271599B27328D78AC28329581B02932927EAF2B328670AA2C328C76AD2E328D77AE2F32866FAA31327E66A732327960A4
3432826AA935328972AD3632826BA93732826AA939328871AD3A328770AC3C32866EAC3D32836CAB3F32907AB140328E78B042328870AD43318D76AF
44329580B34532927CB24832745BA14932836CAA4A327C63A74C32947FB34D32907AB14F328068A950327F67A85132836BAA53327D65A75432775EA4
5532745BA256326C539A5932927DB15A32866FAB5B328872AC5D328A73AC5E32836BA85F328670AA6132846DA862327860A164324933776532442E72
67324E387C68325942866A32523B7F6B32563F836D32654D916E31624B8E6F325942857132523B7E72324933757332533C7F75324E387A7632574183
783260498B79325842847B323D29697C32452F707E324F397A7F32654D8F8032664F8F8232816DA083327F6B9E84327F6B9E86327560988832766198
89326E58938B32725D958B32725D958D317763968E32745F95903269538E9132725E9393325A458194324C3873963243306A97323D2A64993238255F
9A323F2C659B323F2C659C324A37709E32412E66A03271608BA1326B5887A231655383A432665483A531645280A732604E7EA8325B497BA9325F4D7C
AB32564476AC32544273AE3268597DAF3265567BB132615377B23252416FB332443463B532473764B7324C3D67B832473762B9324A3C64BA3244355E
BC32483A5FBE3236294FBF322F2347C032271C3EC132271C3CC332281E3CC4322F2543C6322E2341C732302543C932382D49CA323F364CCC32352B47
CD323B314ACF323B324BD031433B4ED2323F354CD3323A3049D432302643D6313E354CD732443C4FD9323F364DDA313F354DDB323E354DDD31443B50
DE32483F52DF32494153E132332846E232352B48E432392E4CE531392D4EE7323A2F4FE9323A2F4FEA32382C4CEB323E3350ED323B304FEE323D3250
F032403552F132413652F232433953F432494056F532483E55F632473D55F832463C55F932443A53FB32433953FC32403552FD31423752FF323B304F
0034806CA201338774A40333816DA104338571A20633826FA107348471A20933816E9F0A337E6A9D0B337A669B0D347A669B0E33806E9D1033816F9D
1134816F9D1333806E9C1433806F9B1634816F9C17335C4981183357447C1933725F911B335743801D335A45841E335943841F336E579821335F4989
2234806AA524348C77AC25338973A927348E78AE28338E79AD2A33937EB02B338973AC2C338B75AD2D338E78AE2F34866FAC31348B74AF32348D76B0
33337960A535338168A936337F66A938337C62A73933836CAB3A33826AAA3B338972AE3D339681B53F339A85B64033927CB242338C76B043338F79B1
4533917AB246348C75B04733866FAD49348E77B14A33907AB24C348D76B04D339782B54E338F78B150338269AA5133826AAA52337C64A75433765CA3
5633745AA15734917BB259338F79B059338F79B05B33927DB15C34907AB05E338169A85F348A73AD61338D77AE6233866FAA6433573F8465334B3479
66334D367B6833594186693350397E6B335B43886C33543D816E33624A8F6F33624A8F71346E569A7233563F8274334C367875335942857634523C7F
78335B44877934523C7E7B345740827C33533D7E7D33644D8F7F33634C8D803376609B82337D689E83347E699F84337C679D8633664F8E8734735D98
88336B54938A347A659B8C33735E968D337864988E34826F9D9033735E94913479669893335B46819533412E699533412E69973335235D99333F2C66
9A3347346E9B33422F699C3445326C9E3447346D9F333D2A62A1336D5B89A3346D5B89A433614D81A5346C5A87A634645283A834645282AA3363517E
AB33574578AC33544275AD3465547EB0336D5F7FB13462537AB2335D4E76B434443363B534453564B7344A3967B83342325EB9333C2E59BB3340315B
BC33473860BD3340325ABF3335284DC133261B3DC2342C2043C334302445C433302644C6332A203EC733322845C934302543CA333A314ACC33332846
CD33382E49CF33372D47D0333C324BD23440374DD3333D344CD43341384DD6333E344CD83342394ED9333E354CDA3340374EDB333B314BDD33463E51
DE33443B50E033443B50E13441384FE233312645E433342948E533392E4DE734382C4CE8343D3250EA333E3351EB343D3250EC333B2F4FEE34413652
F033413752F034463D55F234483E55F433473D55F533463D55F634443A53F834423853F9343F3451FB333E3351FD333B304FFD34322747FF33312646
00357D69A101357C679F03358471A304358875A50635816DA107348471A20834816EA00A348270A00C35826FA00D357E6B9E0E357A669B10357F6C9D
1135806D9D13347D6A9B14357F6D9C1534806E9B173581709C1935634D8B1A355641801B35604A8A1C345D47871E35624B8D1F34654E8F21348A75AA
2234806AA524358771AA25358E79AE26358D78AE27348E78AE29349682B22B35846CAB2C358E78B02D357B62A62F35836BAB30358A73AF3135927DB3
33359B86B835358D76B13635866EAD3735836BAC39358168AB3A35846CAD3C35907AB33D359079B33F349782B64035957FB54134907AB24334927CB3
44349A85B74635927CB44735917AB349359E89BA4A34917BB34B358E77B24D359681B64E348E78B150359983B75235927CB35235927CB354358D76B1
5634957FB35735937DB35935927CB35A34937EB35B358F79B15D358E78B05E358770AD6035937DB261348872AC62358A73AD64358771AA65355F468D
663559418768344F387D69354D367B6B355A42876D355A42876E34644C906F3561498E7135634B8F72355E468B7334584184753559418576354F397C
78354630727934523C7E7B356F57997C358A75A87D35836EA47F357A639F80357E68A182357E69A083347E699F85347A649C86357E699F87357C679E
8935816D9F8A35725C978C3578639A8D357C689B8E34826F9D90357B679A91357C699A93358A78A0943569548F96354E39759735402C689935392660
9A353A27629B3537255F9D344E3A749E3548356E9F354A3670A1356C598AA23474638DA434705E8AA6356F5D89A7356C5A87A8356C5B86A934635180
AB34685781AC35776889AE35736486AF356E5F82B13560507AB2356D5F80B43566587AB534453564B634423260B735483766B93440315DBB35382954
BC35352651BD35372953BF343B2D54C03533254CC2342C2043C335372A4EC535281E3CC6342D2240C835291F3DC9352C2240CA352E2441CC35372C48
CD34362C48CF34322745D0353C334BD1353B314AD2353F364CD5353C334BD5353C334BD7352D2240D8343A304ADA3440374EDB353C334CDD353E344D
DF3542394FDF34453C50E135473F52E335372C4AE434382D4BE535342948E7353D3250E8343D3250EA343C3150EB35423753EC34413652EE35443A54
F035483F56F135473D55F235463D55F435443A54F535453B54F735403652F8353D3250FA353D3250FB35332848FC34372B4CFE34302546FF34322647
00367C67A001367F6AA203377E69A104377B669F06368673A40736816DA109368572A20A378370A20B36826EA00C36816EA00E36806D9F0F367C689C
11367D6A9C1236806D9D1436816F9D1537806D9D17367C699919365F49891A365F49891B375D47891D366851941E367C65A220368772AA2137775EA2
22378F7AAF2336856FAA25378E78B027369681B327369681B329368C76AF2B36917BB22C368B75AF2E36826AAB2F368A73AF31369F8BBA3237957FB6
3336957FB535369079B336369782B737368D75B13936876FAF3A368B73B13C368F78B33E36A490BD3F36A08CBC4036957FB64236957FB643368B73B1
4536927BB44536927BB448369A85B949369A84B84A36A08BBB4C36947EB54D369782B74E369E89BA50369680B65136927CB453368971AF5436856DAD
56368871AF5736866EAD58368F79B259369883B65B369079B25D369680B45E36907AB25F378C75B061369884B563368B74AE63368B74AE6536695196
66375D458B68364F387D69364932786B365B43896D365D458B6E365D458B6F37674F947136674E947236674F9474365841857536533C807636533C80
78365B448679366D55977B368C77A97C378F7AAB7D36836DA57F367C66A180367B64A08236816CA283368671A485367A649E8636836EA28836816CA0
89367F6B9F8B36725C988C3677629A8D3678639A8F3779659B8F367C679B91367762989336826F9C94366D5892953657427F9737432F6B9936392661
9A3637245F9B3633215B9D364E3A759E36412E689F3648356FA1366C5A8BA23676648FA4367B6B91A536715F8BA73673638BA8366E5D88AA366D5C86
AB3675668AAD36726387AE36726386B037695981B1365D4B79B236594877B43664557BB536605178B73640305FB73640305FB9364B3A68BA36483765
BC36332550BE36382A54BF36483A61C0363D2E57C23637294FC336382B50C536271C3DC636201634C836241A38C936291F3DCA36332845CC362A203E
CE363D334BCF363A304AD0363A304AD2362F2542D3363F364CD4363F364CD5373B324BD736372D48D8362E2342DA36372D49DC363D334CDD363C334C
DE373D334CE03642394FE136484052E3364B4454E436392F4BE636352A4AE736382D4CE936413752E936413752EB36413652ED36463D55EE36494056
F036473D55F136473D55F236453B54F436453B54F5373D3150F6363F3451F8363B2F4FF936332848FA36312646FD36332848FE37332849FF36322747
003776609E023877619E03387C66A004377B669F06387B669F07378B78A608388471A30A378370A20C378370A10D388471A20F38816EA010388370A0
11377A669B13377F6C9D14387D6A9C1538806D9D16387C689B18385C46871A385842841B386C54971D38836CA71E378A75AA1F388973AC2137775EA2
2238917CB123388871AD25388A73AF2637947FB32838876FAE2A37917BB32A38947EB52C37876FAE2D378067AB2F38927CB530379781B63237957FB6
3337927CB535379983B836379781B738389F89BC39378D75B23B38B09DC43C37A48FBE3D37B09DC43E38B5A4C74038A691BF41379882B843378F77B4
45389F8ABC4638A18CBD48379983B849389D88BB4A38A995C14B38A793C04D378E77B34E389A84B950389078B45137917AB453378269AD54378269AC
5638917AB457379079B358389A84B85938947EB55B389781B75D388C75B15E378D76B05F378C75B061378E77B062378D76B064389C87B865377B62A5
66386A51966838563F8569374D367B6B375840866C38452F746E375F478C6F386E559B70386950977237634B907338563F8475387860A276388974AB
78388771A979388670A97A388872A97C378F7AAB7D388C77AA7F388C78AA80388974A882378873A68338846FA584388A75A78637846FA38838846FA3
89388570A38A3776609B8B377A659C8D38836FA18F3779659B90387E6A9D923878639993387560979438644E8B963846326F9738402C699838412D6A
9A373A27639C384834709D374A36719E374D3974A03857437EA1375B4780A237715F8EA337786791A53875638FA638786790A83875648DAA37675584
AB376A5985AC385E4B7FAE376F6086B0385B487BB037695981B237584677B338594778B538574575B737473666B838493868B938443363BB38493967
BC3741315EBE372E204ABE382B1D48C03840315BC23734264EC3373B2E54C5372A1E41C6382A1E41C737271C3BC9382B203ECB382A203ECC37271D3B
CD38392F49CE373C324BD0383D344BD138352B47D3382D2340D5373B324BD5373B324BD73841384DD837382E49DA37302544DB382E2442DD383C324B
DF383E344CE0373F364DE13740374EE237453D51E438443B50E6373D324DE638382D4BE837423852EA38463D55EB37443A54EC38483E55EE37473D55
EF38453B54F137443A53F238413652F3383E3351F5373D3150F738312646F737382C4CF937302546FB38322748FC37312647FD37322747FF38362A4B
0039755F9E0239715B9A0339735C9B04397A649F06397F6AA207397D68A108397D68A00A398C79A70B398673A40D39826EA10E398471A21039816EA0
1139816EA01239826FA014397A679B153978649A17395741811839604A8C1939614B8D1B396C55981D398A74AD1E398872AC1F398E79B021398D76AF
23398870AE23398870AE2539947EB42739826AAC28398C74B12A39876FAF2B39836AAD2C39866EAF2E39957EB62F39957EB73039A490BE3239927AB5
33398971B13539876EB136399179B538398F77B539399983BA3A399F8ABD3C398F77B53E39AD9AC43F39AF9BC44039AF9CC54139AE9BC44339B19EC6
4439B4A1C74639B19EC54839AB98C34939AE9AC44A39B8A6C94C39AB97C24D39AA96C24E39A48FBF4F39A28DBE51399983B95239917AB554398B73B2
5539856CAF5739927BB558399881B85939957EB65B39937CB55C398B74B15E398F78B35F398F77B261398269AC6339917BB36439947DB466399782B6
67395D458B68395B438A6939523A816B39563E856D395A42896D395A42896F3961498F71395E468C72395C448A7339674F957539947FB176398E78AE
78398771AA7939907BAE7A398D78AC7C398E79AC7D398E7AAC7F398C77AA80399481AE8239836DA58339826CA485397F69A286397D67A187396F5799
89397F6AA18A39836FA38C398571A38D398976A48E398E7BA690397F6B9E9139816D9F9339735D9794395F4986963945316F9739412D6B98393C2865
9A393B27649B393F2B689D39513C789E395D4884A0395B4581A139503B76A2394F3B75A43958447DA539513D77A73972618CA83977668FAA3972608B
AB39705F8AAD39675584AE395C497DAF39554277B13963517FB2396F6085B339604F7DB5394D3B6EB7394F3D6FB839423162B939473666BB394E3D6C
BC39453563BD39332451BF39332450C1393A2B56C23942335DC3393A2C55C5392B1F45C639291D42C8392C2142C9392E2442CA39302543CC39251B38
CD392F2542CE3940374DD03940374DD2392E2341D3392B213FD439312643D5393F364CD7393B314AD839443C4FDA393C324BDB39332846DD39372C48
DE393B314BE0393D344CE1393F364DE3393D334DE4393A304BE53941374FE73940374FE8393A2F4CE939443A52EB39473D55EC39463D55EE39443A53
F039423853F1393F3451F3393B2F4FF3393B2F4FF539312646F639302546F839342949F939322747FB39332849FC39352A4AFD39362A4BFF39362B4B
003A725B9B013A77609F033A705999053A745D9C063B735C9B073A7B66A0093B7B65A00A3A7F6AA10B3B7B669F0D3A8370A20E3A816DA1103A8471A2
113B8572A2133A8370A0143B7B669D153A725C9A173A5D4788183A5F488A1A3B5E478B1B3B8169A81D3B8972AE1E3A8B75AE1F3B927CB3213A8E78B1
223B8E77B2243A8C74B1253B947DB6273A846BAD273A846BAD293A9179B42B3A8269AE2C3B8970B22E3B937BB72F3B8E76B5313B8D75B4323B9078B6
333B947CB8353A937CB7363A9982BA383A967FB9393A967FB93A3A9C86BC3C3B9077B63D3A9780B93F3B8D74B5403B8E75B5413AA28CBF433AB7A4C9
443BA792C2463B957EB9473AB5A3C8493ABBA9CB4A3ABBA9CB4C3AB4A2C84D3AB7A5C94E3AB9A7CA503AB4A2C7523BAE9AC4533B9D87BC543B927BB7
553A8A71B2573A9078B5583A9781B85A3B9780B85B3B9781B85D3A947DB65E3A957EB6603B876EB0613A876FAF623A8F78B3633A8C74B1653B9C87B9
663A9A85B8683A563E86693A5840876B3A5840876C3B523A816D3B543C836F3B503980703B553D84723B674F94743B9B87B6753B9A86B5763B9E8BB7
783B947FB1793B9C88B57B3B937EB07C3A917DAE7D3B9480B07F3B9783B1803B8E79AC823B856FA7833A7E68A3843A826CA4863B5B4487873B5D4689
893B806BA38A3B7B65A08C3B79629E8D3B7D67A08E3B836EA2903B8571A2923B8773A3933B7E6A9E943A7B679B963B5D4787973B4C3775983A382562
9A3B422E6B9B3B3C29669C3B3C28659E3A5E4885A03B614B88A13A59447FA33B4F3B76A33A513C77A53A412E67A63A412E68A83A4B386FA93B46336C
AB3A5C497EAC3A695884AD3B3E2B62AF3A604D80B03A614F80B23A5F4E7DB33B534075B53B513E72B73B433164B73B433164B93B423163BB3A493868
BC3A4E3D6CBE3A372855BF3A3D2E5BC13B443461C23A473862C33A362851C43A2B1E46C63A271B41C73A2E2146C93A271C3DCA3A3A2F4BCC3B2D2240
CD3B2B213FCF3A40374DD03B3C324BD23A3D344BD33A312644D43B312745D63A3C334BD73B40374DD83B41384DDA3B40374DDB3A352A47DD3A2E2342
DE3B2B213FDF3A392E4AE13B3D344CE33B3C324BE43A392F4AE53A2C2140E73A3C314DE83B3D334DEA3B463D53EB3A473D55ED3B423752EE3A443A53
EF3B3C304FF13A3C3150F23B312646F33B312646F53A322747F63B322747F83A322747F93B362A4BFB3A362B4BFC3A362B4BFE3B352A4AFF3B35294A
003C7A63A2013C755F9E033B76609F043C77619E063C725B9B073C705999083C725C9B0A3B7E69A10B3C7D68A10D3C7C67A00E3C826EA2103C8672A4
113C816DA1123C826FA1143C7E69A2163C533E80173C614A8D183C695195193C563F831B3C8169AA1D3C866FAC1E3C6D559A203C8E77B2213C8F79B3
223C8C74B1233B8A72B0253C9780B8273C8E76B4273C8E76B4293B876EB02B3C8E76B52C3C927AB72E3C927AB72F3C8B72B4313C8970B3323C927AB7
333C9983BB353C8F77B6363C9178B7373C8B72B4393C9179B83A3C8E75B63C3B9077B63D3C947CB93F3C977FBA403B8E75B5423C8A71B4433B9780BA
453BA38DC0463C9178B7473C977FBA493C967EBA4A3C9780BA4B3C9B84BC4D3C9B85BC4E3C947DB9503CA893C2513CBBA9CC523CB6A4C9543C9178B6
563C9B85BC573C937BB7583C927AB75A3B9780B85B3C9A83BA5C3C957EB85E3C9079B5603C8B73B2613C7F65AC633C856CAF643C957FB7653C9A84B9
673B957EB5683C9079B36A3C664D956B3C664D956C3C60478F6E3C5A42896F3C584087713C60488E723C917BB1743C9C88B7753CA491BB763C9D89B7
773C9883B4793C9883B37A3C937EB17C3C917CB07D3C917CAF7F3C8C76AC803B8E79AC813B8E79AC833C695195843C5A4387863B5B4487873C5A4386
893C816BA48A3C775F9E8C3C7D66A08D3C7E68A18E3C826DA2903C8470A3913C8774A4923C8571A2943B7A659C963C7A659C973C5E4887993C392664
9A3C3E2A689B3C3E2A679D3C3A27649E3B503B78A03C523D7AA13C523D7AA33C55407CA43C4E3975A63C59447FA73C5B4681A83C4D3973AA3B422F68
AB3C503C75AD3C3F2C64AE3C37255CAF3C39275EB13C6A5985B23C5F4D7FB43B554276B53C443266B63C402E62B73B433164B93C4D3B6EBA3C423163
BC3B4B3A6ABD3C3F2F5EBF3C2F204EC03C3E2E5CC13C443461C33C342651C43C31234DC63C281B43C83C30234AC93C2E2247CA3C382B4FCB3C35294B
CD3B2B213FCF3C362B48D03C3B314AD13C392F49D23C3B324AD43C2E2341D53C352A47D73C423A4ED93C3B314ADA3C3C334BDC3C392E49DD3C332846
DE3B2B213FE03C3B314BE13C40374DE23C3C324CE43C3D334CE63C312645E73C3C314CE93C3F354FEA3B463D53EB3C443A52ED3C3C3150EE3C3B304F
F03C312646F13C302546F23C332748F33C332849F53C322748F73C352A4BF73C352A4BFA3B362B4BFB3C352A4BFC3C352A4AFE3C342849FF3C352A4A
003E6D5697023D7A63A2033D745D9D053D6B5595053D6B5595073D755F9E083D715B9B0A3D735C9B0B3D7A649F0D3D7F6AA20F3D7E6AA1103D816EA2
113D8A78A6133D6F5A97143D8873A9153E5A4386173D5C4689183D5A43881A3D7D65A81B3E947EB51C3D947EB41E3D876FAE203D947DB6203D947DB6
223D8C74B3243D9882B9253D8F77B4263D8C74B3283D947DB82A3D9780B92A3D9780B92C3D967FBA2D3D8F76B62F3D8A71B4303E937BB9323D9982BC
333DA08ABF353D886EB3363D886EB3373D896FB4393E8D73B73A3E8A70B53C3D9881BC3D3D9A83BD3F3D9279B8403D957DBA413D9982BC433DA08AC0
443D9F89BF453D9F88BF473D9C85BD493D957DBA4A3D947CB94B3D9C85BD4D3D9178B84E3D957DB9503D9982BB513D9A83BC533DA590C1543EA691C2
563DA08ABE573D967FB9593E9881BB5A3D8E76B55C3D957DB85D3E967FB95E3D947CB75F3D8D74B4613D8C74B3623D8F77B4633D9078B5653D9C86BA
663D9079B5683D9680B76A3D8971B06B3D745AA36C3D70569F6D3D684F976F3D634A92703D684F96723D927BB3733E9E8AB9753D9E8AB8763E9A85B6
783E9984B5793E9884B57A3D907BB07C3D8E78AE7D3D937EB17F3D8D77AD803E866FAA823D6A5297833E695196843E6C5398863D523B7F873D594286
893E7E67A38A3D7962A08B3D7A63A08D3D7D67A18E3D836EA4903D836EA3913D7B659F933D7B659E943D7C679E963D8471A1973D77629A983D513C7B
9A3D3825639B3E34205E9D3D34205D9E3E2E1B589F3D44306DA13D44306DA23D45316DA33E3C2965A53D4D3974A63D523E79A83E4A3671AA3E412E67
AB3D49366FAC3E49366FAE3D422F67AF3D3E2C63B03D3E2C62B23E3B295FB33D645281B53E5F4D7EB63D564477B83D48366ABA3D3C2C5EBA3D3C2C5E
BC3D3E2D5EBE3D332453BF3D372756C03E423160C23D42325FC33D2B1D49C53E21143EC63D241740C73D2C1F47C93D3B2E54CA3D3B2D53CC3D2D2244
CD3D2A1F3FCE3D2E2441D03D362C48D13D372C48D23D3B314AD43E2F2442D63E302643D73D41384DD93D3C324BDA3E3E354CDC3D382D49DC3D382D49
DE3E302644DF3D2A203EE13E372D49E23D3F364DE43D41374EE53D41384FE73D362B49E83D3C324DEA3E483F53EB3E443A51ED3D392D4DEE3E312647
F03D322747F13D332848F33E352A4AF33D322747F53D352A4AF73E362A4BF83D362B4BF93D362A4BFB3D352A4AFC3D342949FE3D332849FF3D302546
003E6D5697013E755E9F023F6D5798043F7A63A2063F7A63A1073E6D5696093F6F58980A3E705A9A0B3F735D9D0D3F735C9C0E3F76609E103F7B66A0
113F7E69A1123F7963A1143F6B5496153F533D80173E70589D183F6B53991A3F9680B61B3F876FAF1C3E7E65AA1E3E876FAF203E957EB7213F947CB7
223E9079B5243F9781BA253E917AB6263F947CB9283EA793C2293F9881BB2B3F9B84BD2C3E937BB82E3F9178B82F3F9982BC303E937BB9323F9D86BE
333F9880BC353E876DB3363F8D73B7373F9077B9393F937BBA3B3F967EBC3C3E947CBA3E3F977EBC3E3E9E87BF403F846AB1423F765BA8433F7D61AE
443F8166B1453F8267B1473F7A5FAA493E977FBB4A3F7E63AE4C3F795EA94D3E856BB24E3E8267B1503E937BB9513F937BBA523FA994C4543EA691C2
563F9881BC573F9780BB583F9880BB5A3F967EBA5B3F957DB95D3F9E88BE5E3FA18BBF603F9A83BB613F957DB8623F967FB9643F9B84BB663E957EB7
663F8F77B5683F8F77B5693F967FB86B3FA48FBE6D3F9C87BA6D3F9C87BA6F3F9A84B8713E937CB4723E9781B6743FA38FBC753FA18DBB763E9A85B6
773F937DB3793F8E77B07B3F907AB17C3F8C75AF7D3F8F79B07F3E8E78AE803F8972AC813F775EA3833E695196853E60488C863E5B4488883F846EA7
893F806AA58A3F826BA58C3E7962A08D3E7B64A18F3E826CA3903E7F6AA2913F7A639F933E7A649E943E806BA1963E8875A4973F8672A3983F79639B
993F5D46869C3F3C28669D3E321F5D9E3F3522609F3F2D1B58A13E3C2865A23F35225FA43E37245FA53F2F1C57A73E47346FA83F37245FAA3E412E67
AB3E44306AAD3E4C3972AD3E4C3972B03F59457EB03F59457EB23E3B295FB33F453369B53F4B386EB63F4B396EB83E3F2E62B93F49376BBB3E372758
BC3F402F61BD3E382859BF3F4F3D6EC03F463565C13F3C2C5BC43F291B47C43F291B47C63F241741C73E291B45C93F33254ECA3F33264DCB3F43365B
CD3F302447CE3F332749D03F352B47D13F352A47D33F362C47D43F2F2442D63E302643D73F41384DD93F3E354CDA3F3C334BDB3E392F4ADD3F40374D
DE3F342947E03F342A47E13F2A203EE33F41384EE43F3E344DE53F3E354DE73E342947E83F362B49E93F3C314CEB3F484053ED3F3D324EEE3E312647
EF3F322748F03E312646F33F362B4BF33E352A4AF53F362B4BF63E362B4BF83F342949FA3F342949FB3F312646FC3E342849FE3F342949FF3F3B2F4F
004068529301406A54950340644E8F04406E57980540765FA007407B64A209406C55950A40644E8E0C4076609F0D40735C9C0E40705999104077609E
114078629E13408D78AE1440614A8E1640634C91174061498F18407960A61A40856DAE1B408269AD1C409781B81E408970B21F40957FB821408970B3
22408F77B624409179B725409B84BC27409C85BD28409C86BE2940A48FC22B40977FBB2C409178B82E409178B92F409780BC31409880BD3240967EBC
33409279BA3540937BBB36409980BD37409980BD39409076B93A40876DB23C406047913D40563D893F405B428E40415F469242406F55A14340644A96
45405C438F46405F459147406B519D4940694F9B4A405F45914B406349954D407156A34F408064B150407F64AF5140977FBC5340AF9AC754409C85BE
55419279BA57409077B858419E88C059419C84BE5B40967EBB5D409C85BD5E409D86BD5F409A83BC61409881BB62409C86BD64409B85BC65409C86BC
6640947CB868408A71B369409179B66B409C86BB6C409E88BB6D419C86BB6F409F8ABC71409680B77240937CB573409680B67540A18DBB76409B86B8
77409D89B979408F78B17A409079B27C408D76B07E408F78B07F408770AC8040846CAA8240674E9483406C539984405F478D8640654D928840856EA8
89407E67A48A40927EAE8B40907BAD8D40775FA08E407B64A190408671A692408874A793408E7AA994408874A695408D7AA897408570A398408874A4
9940755F9A9B404B36769D404631709E403C28669F40392563A14034205EA240311E5BA440372460A5402D1B56A7402B1954A8402E1C57AA402D1B55
AB4034215BAC402C1A54AE40433069AF4046336CB040544079B24045336AB3404D3A71B540533F76B64048356BB840402E63BA403A295CBA403A295C
BC40473568BD40443365BF40443364C0403D2C5DC1403A2A5AC3402E1F4DC4402B1C49C640352653C84033254FC84033254FCA41463761CC4046395C
CD403A2C51CE403A2D51D0403B314AD1413B324BD240362C48D440322746D640322744D7403C334BD94041384DDA403C324BDC403C324BDD403C334B
DE403D344CE040312644E140332946E2402D2340E4403E354DE54042394FE74041374EE8403E344DE9403D334DEB403F354EEC40423850EE40302645
EF40332849F140362A4BF240362B4BF340362B4BF540352A4BF740342949F840342949FA40302545FB40332748FC40342849FD403B2F4EFF403E3351
00415C47880141624C8D03416A5495044168529305426A54950742654F8F08426F59990A417962A00C41654F8F0D426852910F41725B9B1041715B9A
11428771AA12428F7AB01442654E9315417961A41741826AAB18428E76B31A428F78B51B429780B91C428E76B51E42896FB31F42876DB22042876DB2
22418C73B524429A83BD2542967EBB26429881BD28428E75B829429981BD2A419A82BD2C429076B92E41947CBB2F429F88C13142947BBC32428C72B8
3441937ABB3541957DBC36419C85C038419178B939417056A13B415A408C3C42664B983D426A4F9C3F426F54A14042765BA842416D529F43416A509D
4441674C994641624895474163499649425E44914A425C428E4C417055A14D41755AA74F42785DAA4F417A5FAB5141947CBB5341AB96C65442967EBC
55419279BA5742A18AC15842A18AC15A419B84BE5B419881BC5D419D87BE5E429B84BE6041957DBA61429077B862429178B863429077B76542A590C1
66428C73B568428369B069428E75B56B419982BA6C42A08ABE6E429881B96F429780B971419781B872419179B473429C87BB74429882B876429D88BA
77429983B879419883B77A42947EB57C418870AE7E418F79B17F4271579F80426D549B8241634B918342674E9484427B63A586429F8BB788429681B2
8942927DAF8A429682B18B418C76AB8D428C77AB8E42836DA79041836DA59141806AA392428671A794418671A595418C78A897418975A69941826EA1
9A42826DA19B414A34749C424D37789E414C3776A0413E2A68A1413E2A68A2424D3876A442513C7AA6423B2764A741311E59A841392662A94134225D
AB413D2964AC41311E58AE422A1852AF422E1C55B0424A3670B2414C3971B34239275FB541312056B642342258B842312055BA4129194DBB42352458
BC4129194CBE42312154BF423D2C5EC04139295AC241402F5FC3413C2C5CC442453564C6424D3C6AC84142335EC9414B3C64CA423F305BCC423F315A
CD41372950CF4135284CD0413A2F4ED2413C334BD3423D344BD442342A46D642302544D7413C324BD8423D344BDA413F364CDB423E354CDD413D344C
DE413E344CE0423C334BE1422C2240E341332845E4413B314BE5423C334CE741433A4FE84241384EEA413F354EEB423E344DED4140364FEE41372C4B
EF42322746F141362B4BF241352A4AF44134294AF541342849F742322747F841302545F9423A2F4EFB413A2F4EFC41403552FD413F3451FF42463C54
004369529401436B54960243644E8F04435C46870543624C8D07436A54950943654F8F0A4370599A0B437861A10D437A63A20F4369549310437860A2
1143907BB11243826CA91443614A8F1543735A9F17439078B418437C63A919437F66AC1B43937CB81D438C73B51E438B71B51F438970B420438F76B7
2243927AB924439880BD25439D86BF27439076B92843937ABB29439B83BF2B43977FBD2D43977FBE2D43977FBE2F43957CBD30438F75BA32438D73B9
33439177BB3543937ABA36436D539E384362489539435B418E3A435B418E3C437156A33D43775BA93E437A5EAC4043866AB54143AA94C843439379BC
45436F54A24643593F8C47434C348049434F36824A435037834B43664C994D43684D9A4F436E53A05043876BB551439076BA5343A58EC45443957CBC
55439D86C05743A892C55843A089C15A43957CBC5B43977FBD5C439C85BF5E439A82BD5F43957DBB61439076B862438F76B86443A08AC06543A18BC0
6643927AB96843866CB269438A71B46B43A08ABE6C439881BA6E43957EB86F43967FB970439A83BA72439780B874439781B875439E88BB7643A18CBC
7843A18CBC7943947DB57B438870AF7C43947EB57D438D76B17E436F569D8043654C938243654C9383438C76AE84439580B38643A592BA87439B87B5
88439985B48B43907BAE8C438068A68D438D78AC8E438771A99043846EA791438771A893438A75A994438F7BAB96438A75A79743846FA59943836FA3
9A437D68A09B437C679E9D435640819E435640809F434F3979A1434E3878A2435B4584A4436C5692A543634D8BA7435A4582A8435A4482A943523D7A
AB43392661AD432F1D57AD432F1D57AF43301E57B1433F2C66B2433F2C65B3433C2A62B543322057B64334235AB8432C1B51B9432F1E54BA43312055
BC43352458BE43332356BF43433164C143544273C2435D4C77C343544272C443524170C6434C3B6AC8433C2D5AC943332450CA43362852CC432F214B
CE4333264DCF432C2046D043483C5AD243403551D34340374DD443362C47D643312644D743393049D8433C334BDA433F364CDB433D344BDD433F364C
DE433F364CE043352A47E143342947E3433B314BE4433B314BE6433B314BE743362B48E843433A4FEA4340364EEB433E344DED433E344EEE43413750
EF43392E4CF143332849F24335294AF343322747F543312647F643332848F843403652F9433F3451FB43473E55FC43463D55FE43433953FF43433953
0045604A8C014566509203446B549605445F498A05445F498A0744624C8D08446852930A456852930B44654F900D447861A10E447B65A31044816AA9
1144937EB21345644C931444664E9515448870B017448066AC1844674E971A45A48FC11B449D87BE1D44947CB91E448B71B52044947BBA21449982BD
22449279BA2345977EBD25459278BB26458A6FB728459980BF2A44977FBE2A44977FBE2C449278BB2D44977FBE2F448C71B931459278BB3245765BA7
3344967DBE35447358A53644765AA838446E53A13944674C9A3A44684D9B3C446C519F3D45785DAB3F459C83C14044A28AC442449B83C143447A5EAB
4444644A97454559408D4745472E7B49453C24704A44422A764B455F45934D457055A34F44674D9A50447B5FAC5144866AB55345A18AC35445A48CC4
55449A82BF5744A28AC358449E86C15944937ABB5B45957BBC5D459177BA5E45957CBC5F459D86C06145A38DC362449B83BE6445A994C56545BCAACE
66449C85BE68449E88BF6A449178B86B459178B86C44977FBA6E45967FBA6F45947CB970448F77B67244A38EBF74449D87BC75459B85BB7644A28DBE
78459E89BC7A458D75B27B45876EAF7C44836AAD7D447A60A77F447359A280457258A18245A28EBB83449984B684449A85B686458A72AE88449580B2
89458972AD8A44917BB08B459682B38D45907BAF8F45927DAF90448E79AC91448D78AB9344846FA794448A75A996458D79AA97447F69A398457C66A1
99457B65A09C44846FA29C44846FA29E44735D98A0457E699FA14579649CA2456B5593A444786399A544634D8BA744644E8CA844644E8CAA44523D7A
AB4456407DAC4445316DAE45432F6BB04534215BB04534215BB24544316BB344322059B54537255EB74438265DB844311F56B94438265DBB44352459
BC443A295EBD443C2B5FBF4549376BC144594778C244584676C3445B4A77C544433262C644362655C744362755C945584970CB45615472CB445A4D6E
CD44382A52CF4446395DD0444B3E5ED145534862D344413751D444342946D644332846D744312644D8453A304ADA443B324ADB453D344BDD453F364C
DE4441384DE044382E49E1443E344CE3443E344CE34541384EE544382D49E7443C324BE844382E4AEA443D334CEB443D344DEC443D334DEE443F354F
EF44403750F145312646F245332848F444332848F5453F3451F7443F3451F844423752F944473D55FB45433953FC45443A54FD45483E55FF44473D55
00466B54970245654E900346654F910446664F91064668519307455E498A09465F498A0A465C47880B46614B8C0D466A54950E46755DA010466B5498
1146533C811246775EA414467B62A91646795FA71746694F991846917AB71A46A995C41B469D87BF1C469F89C01E46A18AC120459B84BF2146957CBC
22458D74B824469178BB25469076BB26468D73B928469B83C029469880BF2B459379BC2C469D85C22D46957CBE2F46967DBF31467257A532467B5FAD
33467559A83546866BB73646795DAC37467458A739467256A53A466E53A13B466046943D467C60AE3F46A28AC540468B6FB941467358A64345624795
44465A408E46464D348147463B247049464129764A46432B784B4659408D4D467257A54E465A408E5046755AA851468E73BA5346987FBF5446AC96C9
5646A38CC557469076BB5846987FBF5A469278BC5C468D73B95D469177BB5E469279BB5F459D86C06146A189C26246A690C46446A58FC46646BDABCF
6746AA95C66846AA94C56946A089C06B46896FB56D468B71B56E468A70B46F468E75B67146A792C27246927AB873469D87BD7546977FB976469C85BB
7746A48FBF79469A84BA7B46795FA77C46664D967E4570569F7F46785EA780457258A182469A85B883459781B58446A08CBA86468067AA87469079B1
89469C88B78A459681B38B469883B48D46A28FB88F46A08EB790469581B191468C76AC92458670A894468670A896468B76AA97458772A79846816BA4
9A468874A79B468975A79C468571A59E457B669EA0457E699FA146533D7EA3466F5A94A445594382A5465C4685A746574280A8465F4987A946624C89
AB46654E8CAC466B5690AE465B4682B0464E3975B14648346FB24637245EB446422F68B5463F2C65B646402E66B74638265EB94647346CBB46433167
BC46402E64BE464C3A6FBF46675682C1455D4B7AC2463E2C5FC346402F61C4453B2B5CC64666587CC746615278C9465C4D73CB46625574CB46625574
CD465B4D6ECF46554868D045524664D145534862D346463A59D445352949D646352B47D746312645D846352B47DA46392F49DB463B314ADD463C334B
DE463E354CE0463E344CE1453E354CE24641384DE4463D334CE5463B314BE746392F4AE8463D344CE9463F354DEB463A2F4BED463F364EEE46423950
F046443A52F146322747F3463F3451F3463F3451F546463C55F746453B54F846433953F946433953FA46453B54FC46494056FD46494056FF46443A54
00477A62A50147745DA00347654F910547644E900547644E900747604A8B09476A53950A486750920B47604A8B0D47644E8F0E47725B9E104761498F
1147624A911247664E9514477C62AA1547846BAF16477057A018478C73B61A47A994C51B47967EBC1C489B83BF1E479D86C01F489A81BF2148987FBF
22478A6FB824478E74BA2547947ABD2748987FC028479C83C12947A38BC52B479C84C22C48967DC02E48896FB52F485A408E31486C519F32477459A7
34477256A535478468B636477B5FAE38476B509F39486A4F9E3B476147953C48A088C53D487C61AD3E479D85C340476B509E41476449974347432A78
4547482F7D46473B237047473F2674494849307E4A474B32804B47583E8C4D476046944E475C428F50486A4F9D51488D72BA53489B82C25447A891C7
5548A088C457479A82C15848977DBF5947967CBE5B478A6FB85D47947ABD5E47947ABC60479F87C260479F87C26247A48DC46447AC97C76547A18AC2
6747AF9AC96847A993C56947A48EC36B479077B96D478C73B66D478C73B66F48A893C47047AB96C572489F88BF74489780BB7547937BB876489982BB
78479F8ABD79477F65AC7B47664C967C487A5FA97E477359A17F478A72B180488C74B28247957EB68347A18CBB85489B86B986479984B787489A85B7
89479580B48A47927DB28C479580B38D479682B38E479C89B69048907BAF91488A74AC9247826BA79447856EA896488B76AB9747836DA698478771A7
9A47836EA59B47846FA59D48755D9C9F47715A97A04777629AA1486C5494A248675092A4475B4585A548675090A647614A8AA847574280AA47594381
AB48523D7BAC475A4482AE476A548FAF47634E89B1474D3974B24743306BB44736245DB54737245EB747392760B847523E77B9474C3971BB48675486
BC474B386FBD4749366CBF47655382C0484A386DC24761517CC347695980C547604F7AC64867587EC74763537AC9485E4E76CA475D4F74CB475E5073
CD4857496ECF47544769D0485A4E6CD247514563D3474E435FD4473F3354D647382D4AD747332846D9473D344BDA473C324BDC483B314ADD473E344C
DF4740364DDF4740364DE14741394EE2473E354CE4473E354CE647312744E747382E49E947443C50EA483B314BEB48332846EC47392E4AEE473E344E
F0473D324EF1473D334EF247423853F447453C54F548443953F647433953F847453B54F948494056FB47494056FC47473E55FE47443A54FF47453B54
0049856EAC02497D65A70349775FA2044870599B0649725B9D0748624C8E0949624C8E0A496750920B49614B8D0D49745CA00E487860A51048543D83
1149634B9313498369B114498C73B51548745BA317487359A11949A089C11949A089C11B48957CBC1D499B83C01E48987FBE1F499B83C02149987FBF
22498F75BB2449987FC025489B83C126499F87C42748987FC02949A48CC72A48A58EC72C49AA93CA2D49775DA72F485A408E3049674C9B32496B509F
33498164B43449977DC13648785CAB38496A4F9E39486A4F9E3A48654B993C49644A983D487C61AD3F494A317F4049543A8941484E358343483E2674
454938206E464938206E48493E267448493E26744A49563C8B4C48573D8C4D48674C9A4E496248965049654B9951488D72BA53489B82C254499A80C2
5648997FC057489B82C158499E85C35A48947ABD5B499A81C15D49A38CC55E489E85C260489A81BF6149A28AC46249AE98CA6449B7A3CE6549AB95C8
6749B19CCA6849A28BC36949A189C26B49AD97C86C49B9A6CD6E49B09CC96F499A82BE7149A28BC172499F88BF7449A28CC075499E87BE76489982BB
7749967FBA7948755AA57B49634A947C487A5FA97D498268AF7E488870B18049866DB082489680B783498C75B284488F78B386489C87B98749927BB4
8949917BB38A488C75AF8B488B75AF8D498C76AF8E498770AC9049947FB291498972AC93498E78AE94498F7AAE96488B76AB97488E79AC98488F7BAC
9A48846EA69B495E468A9D4961498D9F495F488AA049675092A149614A8CA3495A4384A449584283A649523C7CA7494D3777A849564080AA485A4483
AB49675190AC48584280AE485D4885AF486A558FB149543F7BB249634E8AB34848346FB5495B4681B74959447EB8484D3973BA4972618DBB49655186
BC49645184BD49655383BF48726289C0484A386DC248706186C348695981C44863527EC64966577EC84962527AC9485E4E76CA495C4C75CC4856466F
CD4857496ECF4957496DD0495E516FD1485E536CD349473A5ED44933264DD5482D2145D749362A4CD849362C48DA483D334BDC493F354CDC493F354C
DE493B314AE0493C334BE1493D334BE2493D344CE4483B324BE6493C324BE7482D2240E9493F354DEA493D334CEB49322745EC49352A48EE49392F4B
F0493F354EF1483E334FF2493F354FF348443A54F549494056F749494056F849463C55F949443A54FB49463C54FC48443A54FE48473D55FF49443953
004A917CB3014A8F79B1034A846DAC044A8069A9064A775FA2074A7B63A5094B7A62A50A4A624C8E0C4A6B54980D4A6A52970F4A563F86104A5E468E
114A6B529A124A8C73B5144A8A70B4154A775DA8174AA691C4194AA58EC4194AA58EC41B4AA089C21D4A977EBF1E4A9980C01F4A9E85C2214A9E85C3
224A967CBF244A9E85C3254A9980C1274A9D84C3284A9E85C42A4AA58DC82B4AB29BCE2C4A795EA82E4A6D52A12F4A644998304A684D9C324A624897
334A876BB8354A8C70BC364A795DAD384A7B5FAF394A896CBA3B4A593F8E3C4A432A783D4A472E7D3E4A533988404A5E4393414A573D8C434A472E7C
454A38206E464A3A2270474A39216F494A422A784A4A543A894B4A583E8C4D4A5E44934F4A684D9C504A674C9B514A7054A3534A9075BD544AA48CC7
564AB19BCD574AA992C9584A9E85C45A4A9B82C25B4AAE98CB5D4A9C83C25E4AA28AC55F4A9F87C3614AA68FC6624A9C84C2644AB29DCC654AAD97C9
674AB6A1CD684AB29DCB694AB5A1CD6B4ABAA7CF6C4ABAA6CE6E4AA58FC46F4A9A82BE714A9077B9724A937BBA744AA18BC1754AA089C0764AA28CC1
784A6A509B794A6D529D7B4A866CB17C4A8D74B57E4A967EB87E4A967EB8814A8167AC814A8167AC834A8369AE844A8066AC864A8269AD884A7C62A9
894A7C63A88A4A866EAE8B4A8A73AF8D4A846CAC8E4A846CAB904A927CB1914A8E77AF924A8B74AD944A8E78AE964A8F7AAE974A8F7AAD994A7B63A3
9A4A6A52969C4A654D919D4A6E57969E4A654D919F4A5E478AA14A5E4789A24A60498BA44B624C8CA54A564081A74A584282A84A675090AA4A6A5392
AB4A715C94AC4A6C5692AE4A6B5491B04A5A4582B14A5A4582B24A584380B44A58437FB54A523D79B64A4D3974B84A68548ABA4A6C598BBB4A4C396F
BC4A45326ABD4A534076BF4A72618AC04A675484C14A564476C34A695883C44A6B5B83C64A695A81C74A68587FC94A5C4B77CB4A4C3A6BCB4A4C3A6B
CD4A463664CF4A52426BD04A55476CD14A3F305AD34A40325BD44A3D2F56D54A3F3158D74A382B4FD94A3A314ADA4A392F49DC4A42394EDD4A3F364C
DF4A3B314ADF4A3B314AE14A3E354CE24A3D344CE44A3D334BE54A42394EE74A3B324BE94A332846E94A332846EB4A392F4AED4A3F354DEE4A3A304B
EF4A2E2342F14A2C2241F24A3F354FF34A443A53F54A493F56F74A443A54F84A453B54F94A463D55FA4A473E55FC4A443A54FD4A443953FF4A433953
004B8B75B0024B937EB4024B937EB4044B8B75AF054C8F7AB2074B7962A4084C836CAB0A4B745D9F0B4B6B54970D4C5B448B0F4C553E860F4C553E86
114C947CBA134B8D74B7144C7E63AD164C947CBB174B9B83BF184CA189C31A4B9E86C21B4B9F87C31D4C9379BE1E4C9F86C41F4B9C83C2214B9B82C2
234C967CC0244CA189C6254CA087C5274B9B82C3284B9479C0294B957BC02B4B9F86C32D4C6147962D4B664B9A2F4C644999304C634998324B684D9D
334C8F73BE354B8467B7364C8265B6374B795CAD394B9B80C43B4C4B32813C4B452D7B3E4B573D8D3F4B4D3382404C4D3483424B573D8C434C5F4494
444B4B3180454B422A78474B3D2573484B38206E4A4C4128774C4C4F36854D4B674C9C4E4B604594504B6A4F9E514B6C50A0534B8F74BD544C9E85C5
554BA48CC7574BA38AC6584C957BC05A4C9E85C45B4BA68EC75D4B9D84C35E4BA088C4604CA68FC8614CAC95CA624B9A81C1644CA68FC7654C9F87C3
674C9177BC684C9E85C2694BB7A2CE6B4BBDAAD16C4BB39ECB6E4B9C84C06F4CA993C6704BA189C2724B977FBD734BA18BC1754BA08AC0774C7B60AA
784C9279B9794B866CB27B4B8C73B57C4C9982BC7E4C957EB97F4C9C85BC804C7A5FAA824B7C62AB834C7A5FA9854B775DA6864B6A519A874C664D96
884C694F988A4B7259A18C4C674E968D4C7C62A88F4B8870AD904B8B74AE914C8E77B0934B8D77AF944C70579D954C785FA4974B856FA9994C745CA0
9A4B765EA09C4B6F579A9D4B5D45899E4C6B5397A04B60488BA14C806BA2A24B5B4487A44C664F90A54B675190A74B735C98A84C513B7BAA4C745E98
AB4C6B5592AC4C654E8EAE4B725D95AF4B67518DB14C5C4684B24B5F4987B34B634D8AB54C5F4A85B64C4F3B76B84C3E2B66B94C48356EBA4B433069
BC4B76658FBD4C675487BF4B77678EC14B655382C14C665484C34B635180C54B61507EC64B5C4A7BC74C564476C94B61517ACA4B534272CC4B493868
CE4B453564CF4C483866D04B473863D24B4A3A64D34C493A64D54B3D2F57D54C40315AD74B382B50D94B392D4CDA4B372C48DC4C3B314ADC4C3B314A
DF4C3F354CE04B3C324BE14C3D334BE34B3C324BE44B3B324BE54B41384EE64C392F4AE84C3F364DE94B2F2443EB4C2D2341ED4B322746EE4C372D4A
EF4C40374EF14B3A2F4CF24B352A4AF44C3D3250F54B453B54F64C453B54F84B463D55FA4C433953FB4B443A53FC4C433953FE4C443953FF4C423853
004D8B75B1024D8A73B0034D8871AF044D8972AF064D927CB3074D9681B5094D8872AE0A4D7F68A70B4D6B53990D4D6048900E4D6249920F4D614991
114D866CB3124D977FBC144D785DA9164D9D86C1174D9E87C2184DA58FC6194D8F75BB1B4D9B83C21C4D967DC01E4D9A81C21F4D9C83C3214D9F86C5
224DA087C5234D9E85C5254DA188C6274D9479C0284D957AC1294D977CC22A4D6F54A22C4D694E9D2E4D694E9E2F4D573C8C304D604595324D9A80C4
344D785BAC354D7C5FB0364D8265B6384D8F73BF394D6045953A4D472E7D3C4D5036853D4D5137873F4D4D3483404D4C3282414D523888434D5F4495
454D573C8C464D503786484D3E2674494D4229784A4D4F35854B4D4F35844C4D4B31804F4D614696504D674B9B514D5E4393534D7054A4544D8569B8
564D9479C0574D9479C0584D9C82C4594D9D84C45B4D9E85C55C4D9D84C45E4DA289C6604DA58DC7614DA68EC8624DA58DC7644D9B82C2664D9A81C1
674D8C71BA684D9D84C26A4DA48DC66B4DAA94C86C4DA892C76D4DA48DC56F4DA38CC4714DA891C6724DAE99C9734DA68FC4754D7C60AE764D9077B9
784D977FBC794DA892C47B4D977FBB7C4D8368B17D4D7B60AC7E4D775CA8814D856BB1824D8E76B5834D886FB2844D8167AE864D6D539D874D664C96
894D7157A18A4D654C948C4D644B948D4D6A50998F4D9781B6904D927CB3924D6D549A934D60478E944D6A5198964D8770AC974D8F79AF994D6E569B
9A4D6C53999C4D735A9F9D4D6E57979E4D6B5397A04D77609EA14D6F579AA34D574083A44D695293A54D8773A6A74D8B77A6A84D9583ABAA4D8F7CA7
AB4D8571A1AC4D6F5894AE4D634D8BAF4D56407FB14D3C2866B24D3C2865B34C68538DB54D4A3672B74D665188B84D6D598EBA4D58437DBB4D604C84
BC4D523F78BE4D513D76BF4D55417AC04D59447DC14D4C3971C34D4B386EC54D463469C64D4D3B70C74D544176C94D523F73CA4D5A4877CC4D493869
CD4D483768CE4C483766D04D574870D14D4F3F6BD34D594B6DD44D504267D64D42335CD74D3B2D54D84D3A2C52DA4D362A4CDB4D342947DD4D3D334B
DE4D3C324BE04D3A304AE14D3F364CE24D3E344CE44D372C48E64D2C223FE74D362C48E84D433A4FEA4D322745EB4D2B213FED4D291E3DEE4D322746
EF4D3B314BF14D332847F24D362C49F44D3A2F4DF54D443A54F64D443953F84D433953F94D433853FB4D443A54FC4D433953FD4D413652FF4D3D3150
004E8972B0014E8B75B1034E8C75B1044E8A73B0054F8B75B1074E8A74B0084E917CB30A4E826CA90B4F674F960D4F664D960E4F765CA5104E947BBA
114E8B71B7134E856AB4144E7D62AE154F9A82C1174EA38CC5184F9A81C11A4F9A80C21B4E9B82C21C4E9E86C41E4E987EC11F4E997FC2204F9D83C5
224E9E84C5234EA087C6254EA48CC9264E8C70BC284E8568B8294F6247972A4E573D8C2C4E6C50A12E4E5137872F4E4E3584304F583E8E324E8A6EBB
334E7B5FB0354E7357A8364E765AAB374F654A9B394F4D34843A4E4F35853C4E573D8D3E4F4E35853F4E4C3383404E462D7C424E563C8C434F523888
444E5B4090464E614697474E4E3484494E452C7B4A4E452C7C4B4F4C32824D4F5E43934E4E614696504E604595524E583D8D534F583E8E544F5B4090
564F8669B9574E9E84C5594FA68DCA5A4E977DC25C4F9B81C45C4EA289C75E4EA58DC8604EA992CA614FAA93CB624EAA93CA644E9C83C3654FA68EC8
674E997FC1684E9479BE694EA189C46B4EA790C76C4FA28AC56E4FAD97CA6F4EAD97C9704EB5A1CD724EAC96C8734FA189C3744E775CA7764E9C84BF
774E9178BA794E886EB47A4F7156A37C4E775CA87D4E7A5FAB7F4F8065AF804E886FB3814E8B72B5834E9780BA844F9179B7864F9078B6874F9881B9
894E7258A18A4F6E549E8C4F6148918D4E6A50998E4E7158A0904E745AA1914F6B529A934F644B92944E5C448B954F6A5198974F785EA4984F7A62A5
994F775EA39B4F7960A49D4F8A74AB9E4E70579B9F4F6D5599A14E5F478BA34F907CACA34E8671A6A64E8E7AA9A74E8D7AA8A84E8470A2A94E6D5694
AB4F574182AC4E584282AE4E705A96B04E634E8AB14F685290B24E553F7EB44E776495B54E766394B74E503B78B74F412D69BA4E4C3872BB4E48356F
BC4E4C3872BD4F67538ABF4E4C3871C04E4D3A72C14F533F77C34E614E81C54E47356AC64E4A386DC84E4D3B6FC94E4E3C70CB4F554376CC4E413061
CD4E4E3D6ECF4E473766D04E4C3B6AD14E4D3C6AD34F53446CD54E5C506DD64E4C3F63D74E45365DD84E3C2E55DA4E33274BDB4F322649DD4F2D2341
DE4F322745E04E3E344CE14E40384DE24F3B314AE44F2F2542E54E2F2442E74E261C3AE84E2C2240E94E2F2441EB4E372D48EC4F231938EE4F271D3B
EF4E352A48F14E322746F24E423850F34E3E334EF54E433853F64F443A54F84E443A54F94E443A53FB4E3F3551FC4E3D3250FD4F3D3250FF4E3C3150
0050927CB60150927DB503508B74B104508972B0064F8B75B107508C75B109508770AE0A4F6C55990C50755CA50D506F56A00E508E76B71050947CBC
11509C84C01250795FA91450A48DC615509980C11750987FC1184F9A81C11A509F86C51B509F86C51D4FA48CC81E509B81C41F509C82C4214F9C82C4
22508063B32450977CC325509D83C627506A4F9E28505F449429505F44952B4F6C50A12C50583D8E2E50482E7E2F504F358531508567B932506D52A3
335061469634505C41923650593E8F3850543A8A3950452B7C3A505238883C504E34853E50664B9C3F506A4FA04050684C9D41504C33834350482F7F
44504F358545504F358547505238884850482E7E4A503F26764B50482F7F4D506348984E5065499A50505F44945250573D8D53505B40905450543A8A
555062479757508D70BE58509276C05A509B81C45B509C81C55D50B19ACF5E50AB94CC604FA991CA6150AE97CD6250AA92CB64509378BF6650A087C5
6750AA92CA6850AD97CC6A50A68FC86B50967CBF6C509076BD6E50A189C46F50AD97CA7050B19CCC7250A892C7744F694E9B75508569B476508D73B9
7750896FB679506248957A507358A47C4F775CA87E507156A27F50856AB28050957CBA8250A28BC083508D74B6844F9179B786509B85BC874F9881B9
8850755BA38A50765BA58B50755BA48D506A509A8E505A418A90506A519991506C529B93506B529A9450775DA495507C62A89750785EA5994F775EA3
9A507960A49C50917BB09C50917BB09E50765DA1A04F61498DA150826BA6A2507D67A2A450584184A65061498CA75061498CA85060498BA950543E7F
AB50594284AC50594384AE50473272AF504C3777B150463170B25045306EB44F614B89B5503D2A67B650473370B750422E6BB9504C3874BB4F503C77
BC5068548CBD50634E89BF505F4A84C050533F79C24F554179C350443169C450342359C650322157C850362559C9503F2E62CA50473669CC4F4A396B
CD50362657CF50402F60D050483768D250503F6DD35051416CD45054456DD64F594C6BD750534567D94F35274EDA5032254BDB50302348DD502F2444
DE4F322745E050392F49E150322745E24F3B314AE450342946E5502F2442E7502A203EE84F2B213FEA503C324AEB4F281D3CEC50241A38EE50281E3C
EF50241A38F1503E344DF25040374FF4503F354FF54F3F3450F7503D3250F8503C3150F9503D3250FA503C3150FC50403551FE503F3451FF503E3351
00518C75B302518F79B40351937EB604518E78B305518B75B207518972B008518973B00A51654D940B52745AA40D517258A20E519178BA10519E87C2
11519E86C212517F64B11452A992C91551A189C517529F86C51851A28AC719519F86C51B519E85C51D51A087C71E51A38AC81F519F86C72151775CAA
2251694E9D2451967BC325519B81C426517559A8285161469629516146972B515B41912C515137872D51432A7A2F514C3282305161469632526B4FA1
335162479835515D42943751402777375140277739515137883B51553A8B3C51472D7E3E516E52A43F516C50A240516D51A2425150368643524B3182
4451452C7C45514A308147514E348449514D33844A51442B7B4B514D33834D515F44954E516246975052583E8F51514C338353515B40915451472D7D
555263479857518E72BF5851967BC35A51967BC35B519F85C75D51B6A0D25E51AE97CE5F51B19BCF6152AA93CC6351AE97CD6351AE97CD6551997FC2
6751AD96CC6851B099CD6951A58DC86B519278BE6C529176BE6E51A189C56F51AA93C97052A48CC672519E86C37351937BBB7551866AB576518A70B8
7751674E997951775BA87B519E86C17C51A48DC37D519A82BD7E527F64B080518B71B682519A82BD8351937BB984519982BC86528E76B688516A509B
8951775DA78A518268AF8C518E75B48D517A60A98E51775DA79052886FB09251765CA39351856CAD94528971AF9652937DB497518B74AF9851866FAC
9951876FAC9C517B62A59D5170579D9E51816AA79F51695195A1528771A9A351584185A451584185A5515F488CA75261498CA8515E4689AA514E3879
AB514B3577AC51503A7BAE514B3676AF514B3575B151463271B2524F3979B351432E6DB5514A3573B651473370B85165508AB9526E5992BB51776494
BC516D598EBD51756392BE5169558CC152513D77C25156427BC3514E3A73C551342359C651322056C8523E2C62C9513D2B60CA513F2D61CC5139285B
CD51342456CF51433263D051443363D151493868D35154446FD4514B3B68D5514D3D69D851554868D9514B3D61DA5134274DDC512C2044DD512C2142
DE512A203EE051352A47E151302543E351342A47E4512C213FE5512C213FE7513D334BE9513E354CE9513E354CEB513C324BEC51392F49EE52241A38
EF52241A38F15141384EF35141374FF4513F364FF5513F354FF7513C3150F8523F3551F9513F3451FB513F3451FC513F3451FD52392D4EFF51392D4D
00539D88BC01539781B903528A73B205539079B50652917BB507538D76B309535D458C0A52543D840B52745AA40D538A70B70E539A82C010539D85C2
1153755BA612538D72BA1453A58EC816539A80C317529F86C51853A78FCA1A53A38AC81B53A38AC91D539B81C51E52A38AC91F52AE96CE2153775CAA
2253A58CCB23536A4F9F25535A3F902652654A9B285361469729536146972B535D42932C5353398A2E53432A7A2F52462C7D31527053A532526B4FA1
33536F53A5355353398A3653553A8B38536B4FA139525E43943B52593F903C526C50A23D535D42943F52664A9C40526B4FA141525B409143524B3182
4453442A7B46535036874752573D8E4953573D8E4A524C32834C525036864D53583D8F4E535E43945053684C9E51536B4FA15353654A9B54534C3283
5553664B9C57539276C258538A6DBE5A529377C15B529E84C75C52B7A1D35E53AC95CE5F53AC95CE6152AA93CC63539F86C764529D83C565529E84C5
6753A188C76852A891CA6A53A189C76B539E85C56C529176BE6E529D84C36F53A28AC671539D84C372529980C17353755AA774527458A777536B509E
78537E62B079538F75BA7A536E53A17C537358A57D52876CB57E538C72B78053A690C48152AD98C78352A28BC184529982BC85538D74B787527D63AC
8953785DA88A527E64AD8C53927AB78D539A83BA8E529078B59052886FB092538B73B293538A72B194539781B795529079B39753856DAC9852856CAC
9A527F67A99B53846CAB9D5371589D9E538973ADA053735B9EA1535F478CA353634B90A453573F84A553523B7FA6525D4689A85360498CA95377609E
AB5379639FAD537A649FAE52725C98B0536E5796B1535D4786B2524F3979B352523C7CB552513C7AB65367518EB852705B93BA536F5A92BA527D6A98
BC527E6C98BE5369548DBF5369548CC053644F88C1535C4782C35247336CC553412E66C6533B2960C75338265DC952412F65CA533C2A60CC52402F62
CD53463467CF52453466D052493869D153433263D353493868D4524B3B69D6534E3E6AD75253456AD85356486BDA52504463DB52392B52DD522C2043
DE522D2242E052312644E1532F2442E2532E2442E453261C3AE5522E2341E753372C48E8533E344CE9533F364DEB523D344CEC533B314BEE52241A38
EF53231937F1532E2341F2533B314CF3533E344DF552433951F653423851F8533C304FF9523F3451FA53382D4DFC52392D4EFD52392D4EFF533E3351
0054A18CBE01549E89BD03549C87BB0554917BB60654937CB60754907AB50854765EA40A5469509A0B54634A940C546F55A00E549C84C110549E86C3
1254987FC113549C83C31454AD96CC1654A188C71754987EC218549A80C41A54A58CCA1B54A890CC1D549479C21E549A7FC51F546A4F9F21549D83C6
2354674B9C24546E52A42554654A9B275464499A285463489929546B4FA12B546045962C546045962D544F35862F5463489A30547A5DAF32547154A7
33546F53A5355463489A36544E34853854684C9E3954674B9E3B546C50A23C545F44963D545D42943F545A3F9140545F439542545A3F9143543F2677
445440277846544D338447544C328348544F34864A54553A8C4C544C32834D54694D9F4E546D51A34F546A4EA051546A4EA053545F449554544B3182
56549B80C75754A68CCC58549A7FC65A549B80C65B54AF98D05D54A58CCB5E54A289C95F54A389C96154B199D06354997FC464549C82C566549479C1
6754A289C86854A188C76954A68ECA6B54A48BC86C54A289C76E54A78FC96F54A28AC670549E85C472549D84C373547357A67554785DAA7654785CAB
7754785CAB7954785DAB7B547257A47C547F64B07D549D85C17F54A38DC48154967EBD8254977FBD8354937ABA85547E62AF86547C61AD88547C61AC
89547D61AD8A548C73B58C549881BB8D549C86BC8F54947CB79054927BB691549781B992548F77B49554967FB69654937CB59754765DA399547C63A6
9A547B62A69C548F79AF9C548F79AF9F54775EA3A0546B5298A15460488EA2545F478CA454574084A554513A7EA754584185A85478619FAA54745C9D
AB5471599BAC547E68A1AE54816CA2AF547C679FB154816CA0B2546E5794B354695390B5547B679BB7547F6B9CB85484719EB95484729EBB5468528E
BC5465508CBE5469548DBF54634D89C05458437EC15457437DC3545E4983C554443169C6543B2960C7543B2960C954402E64CA543E2C62CC54443266
CD5449376BCE54413063D0543C2C5ED254423162D254423162D4544B3A6AD6544A3967D75456476DD95456486BDA54574B6ADB54564A67DD544F4460
DE544C415CE0542F2443E1542C2140E2542C2140E454291F3DE554372D48E754322845E954322844E954322844EB54433A4EEC5442394EEE543A304B
EF54382E49F1542C2140F254392E4AF45441384FF554433A51F754403651F854392E4EFA543B2F4FFB543C3150FC543E3350FE54403551FF543F3451
00558E76B50256917AB70355A08CBE05569E89BD0656A08CBE0755927CB70956634B940A565C448E0B556D549E0D559A81C00F569B82C20F55987FC1
11569980C21355A790CA1456A890CB1556A38AC917559378C11856A58CCA1A56AC94CE1B569B80C61C56A389CA1E557C60AF1F56A288CA2155A086C8
22556D51A224556C50A22555694E9F26556F53A428556C50A229557054A62B56694DA02D55492F802D55492F802F556A4EA13055775AAD32567054A5
33556F54A535567659AC3656624699385554398B39555D42943A5665499C3C555E43953D564D33853F565D42944055543A8C42564B318343554C3284
45564B318346554D33854755482E804956684C9E4A565D41944C556045974D566146984E566A4EA050565B409251565C4193535554398B54565E4395
55557156A55756A288CB58569376C35956977BC55B56A48BCC5C56A58CCC5E559F85C85F559C82C76156AF97D063559A7FC56455967BC36556977CC3
66569C82C66855987DC36955A48BC96B55A78FCA6C55A890CA6E56AE97CD6F56AB94CC7055A289C772568468B573557257A475567559A876568468B5
7756876BB879558366B47B558E73BA7C56977DBF7E55957CBD7F559D85C180569E86C182568065B183566F54A18555765BA786569076B988568C72B7
89567D62AB8A56A48EC28C569E88BE8D559B84BC8F559881BA9055967FB89256937BB793559882B994558C74B295558870B097557960A698569680B6
9A569984B79B559C87B89D558871AD9F55654D93A0565E468DA156674F95A356725A9DA4567B63A3A6567D65A3A7568069A6A8557A63A0A9568771A8
AB557C66A2AD55705899AE55755E9DAF5578629DB1558672A3B255826EA1B4558571A1B5568672A2B6567A659BB856675190B955816E9DBA558978A0
BC568A79A0BD56826F9BBF5669548CC0565E4984C25657437EC4565C4782C555503C75C655433068C7553F2D64C955433167CB56453369CC564D3A70
CD56513E73CF553B2A5DD0553A295BD2563E2D5FD355463566D455483767D6554D3C6BD7554F3E6BD9565F5272DA55544669DB55504366DD554F4261
DE554E435FDF553F3354E1552C2240E255251B39E4552B213FE555291F3DE755271D3BE8552E2442EA55251B39EB55281D3BEC55382E49EE562F2442
F056443B50F156433A4FF3553F364EF4553F354EF555423950F755413751F8553D3250F9563F3551FA563E3351FC553F3551FD563D3250FF553C3150
00579680BA01579882BB03579882BB05579079B706578E77B507577D65AA08575B448C0A57735AA30B579980C00D579A82C20F579E85C31057866AB7
1157A48CC81357A28AC814579C83C51557A087C81757A990CC1957AD95CF1957AD95CF1B578E71BF1C56A389CA1E57997EC520576F53A321575A3F91
22576B4FA12457694EA025576C50A227575F449628576045972957694DA02B57674B9E2D57664A9D2E577054A72F576E51A43057785BAE3257A186CC
3357AB92D135579E82C93657A187CB38578E71C039578E71C23A579477C53C577A5DB03D575A3E913F5761459840574E348642574E34864357593E91
4457573C8F4657452B7D4757442A7C49575035874A575035884B575036884D57583D8F4E57664A9D4F5765499B52574C328352574C328354578F73C1
5657A48ACC57579478C458578D6FC05A57977BC55B579C81C85D57A187CA5E57A389CB6057A58CCC6057A58CCC6357A187C964579D82C76557A086C8
67579A7FC568579C81C66957997EC46B579F85C76C57B19BD06E57A68ECA6F57A58CC97157896DB97257866AB873579176BE75577D60B076578A6EBA
7857957BBF79579D84C37B57967CBF7C57997FC07D57967DBF7F57A28AC48057A088C38257785CAA83577F63B085578E74B986579077BA87578D73B8
89578C73B68A579880BC8B579A83BD8D579179B88E57967EBA90578D74B591578F77B692579881BA94576F559E96578B72B297578870B098578870B0
9A57755BA29B577157A09C576149909E57513A809F575E468DA157695196A2579884B4A3579985B4A5566E569AA757826BA7A8578771A9AA578C77AB
AB576E569AAD576D5599AE575A4386B05778629DB157745D9BB25776619BB4578874A4B5578B78A5B7577D699DB8578572A1BA578D7CA3BB577E6B9B
BC5786749FBD577A6698BF57745F94C057735F93C257735F91C3576C588DC55756417BC65758447EC7575B467FC9575F4B82CB574C396FCC5747346B
CD57503D73CE574B386DD057463468D1573C2B5ED3573F2E60D5574B3A6BD65751406FD757503F6DD95752436CDA5757496DDB5756496BDD57524566
DE57504463E0563C2F52E1573C3050E2572E2341E457362B48E657291F3DE7572B213FE857312745EA572A1F3DEB57241A38EC57211735EE572B213F
EF57332946F057433A4FF2573C324CF3573B314CF5573C324DF757463D53F857423852F9573C3150FB573E3351FC573E3351FD573E3351FF57413752
0058927BB80158937DB90359927AB804589882BB0658957FB90759654D950958533B850A58896FB60B589E86C30D589A81C20E589F87C40F596F54A2
1159A188C81259A188C81458A086C716588E72BE1758AD95CF1859A88FCD1958AD95CF1B598367B61C59977BC51E58997EC71F589F85C9215864499B
2359674B9D245864499B2558694D9F26585F4395285863479929586F53A62B587256A92C587255A82D597659AD2F58785BAF3158A58BCE3258A186CC
3458AD93D33559A98FD13658A78DD03758A68BCF3958B49BD63B59AC92D33C588B6DC03D586B4FA23F596F52A64058553A8D4159563B8E43585F4396
44596044974659482E804759442A7C49584A30824A585136894B5953388B4D58664A9D4E5864489B505860449751584C328353589073C15458AC93D1
5558AD94D157599C80C958589377C45A58977AC65B589A7FC75D589D82C85E58A990CE5F58A48ACC6058A88FCD62589579C46458A88FCD6559A086C9
6758A086C868599E83C76A589B81C66B589F85C76C59A289C96E58A086C76F58896CBA7059987EC27258977CC17358775CAA75599074BE76588165B4
7858A48CC77959A890C97A59B19BCD7C58AD96CA7E58A189C47E58A189C48059967DBE8158785DAA8359896EB885589178BB86599B83BF88599880BE
8959977EBD8A588F75B88C589279B98D589178B88F59664D978F589077B69158775DA693597E64AB95588E76B49658856CAE97586C529C98594A327B
9A585139819B58543C849D598068AA9F58684F97A059947EB4A1599984B6A258A18DB9A4598F7AB0A558826AA8A7588069A7A859816AA7AA58775FA0
AB597961A2AC59816AA5AE59654D91AF58725B9CB1597A63A0B2586D5597B4586E5796B55978629DB75878629AB858705A96B959624C8ABA587F6B9D
BC58816E9DBE59745F96BF58756195C059776496C258715D91C3586C578EC55868548AC6585D4982C7585D4882C9585D4981CA58604C83CC5957447B
CD584E3B71CE58443268D058473569D258443366D358413062D459413063D659453465D7584E3C6CD85852426EDA5857496EDB584E3F68DD584B3C63
DE584A3D61E0584C405EE158403355E258342849E4593E354CE558352B47E7582B203EE859352B47E9582C2240EB593C334BED58251B39EE58281D3C
EF58302544F1593F364DF2583D334CF4593A2F4BF5583C324DF75940364FF859484054F9583E3351FB59453B54FC58423853FE58453B54FF58433953
005A917AB9015A8D75B70359927AB8055A917AB8065A7E65AB075A5D458E095A775DA90A599379BD0B5A896DBA0C5A9D84C40E5A8E73BC105A8E72BE
1159A188C8135AB59ED3145AAE97D016599C81C61759A68CCC1859A88FCD1A5AA68CCD1B5A9F84CA1D5AA78DCE1E5AA68DCC1F5A6C50A2205A7154A7
225A674B9D2359674B9D2559583D8F275A674B9E285A7A5DB1295A795CB02B5A7558AC2C5A6B4FA22D597659AD2F5A9C80C9305AA287CE3259A68BCF
345AB096D5355ABBA3DA3659AA8FD1375A9F83CC3959AE94D33A5AB49CD73C5A8C6EC23D59664A9E3F5A7356AA405A6A4DA1425A573B8F435A5D4195
4459604497465A482E81475A482E80485A43297B4A5A492F814C594E34864D5A4E33864E5A583D904F5A593D90515A54398B525A8064B35459A990D0
555AB59DD6575A9D82CA585A9A7DC85A5A9376C55B5AA287CC5D5AAA91D05E5AAA90CF5F5A9F84CA615A9A7EC762599A7EC6645AA389CB655AA287CA
665A997EC6685A9C81C76A5A977BC46B5AAA91CD6D5A8164B46D5A8164B46F598266B5715A7356A7725A775BAC73598063B3755A7458A8765A795DAC
7859A28AC7795AA28AC77B5AAC95CB7C59A992C97D5A9C83C37F599D84C2815A7B5FAE815A7B5FAE8359896EB8845A876BB686599B83BF875A9980BF
895A9379BB8A5A9981BE8C5A9E87BF8D599981BC8E5A795EA9905A937BB99159765BA5935A7B61A9945A684F9895597157A09759563D87985A644A94
995A6F559E9B594C357D9D5A8971B09F598E77B1A059947EB4A1599984B6A25A937DB3A45A8A73AEA55A8D77AFA759826BA8A85A7C63A5AA5A7A61A3
AB5A7C64A3AC5A6B5396AE5A7F69A3AF5A735B9CB05A846FA5B2596C5495B459745D9AB55A7E689FB65A8672A4B85A725C98B95A654E8FBB5A5C4686
BC5A614A8ABD5A574180BF5A705C91C15A5A4680C25A54407AC35A59457EC55A756391C65968548BC8597C6B93C959796891CA5972608CCB5A7C6C91
CD5A513E75CF5A534075D05947356AD15A4C396ED35A48366AD459413063D65A473567D75A433263D8594E3D6CDA5A53436DDB594D3D68DD5A372853
DE59372952DF5941345AE15A544962E25A3C3053E45A3A304AE55A372C48E65A322745E85A372C48EA5A382E49EB593C334BEC5A3D344CEE5A281E3C
EF5A281E3CF05A352A47F25A2E2341F45A3C324CF55A392F4AF65A392F4BF75A433950F959494056FB59453B54FC5A453B54FE59433953FF5A483F56
005B9E89C0015B9B85BE035B937CBA045B8E77B7065B735AA3075B543C86085B5C438E0A5B9277BE0C5B8A6FBB0D5BA48CC80E5B785CAB0F5B7B60AE
115CAF98D0125BA890CD145BA187CA165CB29AD3175BB199D2185BAE96D1195BAE95D11B5BA68CCD1C5BA186CB1E5B765BAA205B795CB0215B7357AA
225B5E4396235B5C4093255B573C8F275B6A4EA1285B7A5DB1295B7356AA2B5C7A5CB12C5B664A9D2D5B6F52A62F5BB298D6315BA084CD325BA78CD1
335BBBA3DA355BC0A8DD375B9E81CC385BA489CF395BAA90D23B5BA084CD3C5B987BC93D5B65489C3F5B62469A405B5D4195415B573B8F435B593E92
445B5D4195465B4E3387485B462C7F495B5136894A5B583C904B5B51368A4D5B42287A4E5B5B4093505B53398B515B573C8F535BA88ED0545CA58ACF
555BC0AADC575B9D81CA585B9C80CA5A5B9679C65B5BAA90D05D5BAC92D15E5BAB92D0605B8669BB605C8D6FC1625B9C80C8635BAC93D0655BA58BCC
675BA489CB685B9F85C9695B997EC66B5B9E83C86D5B8F72BF6E5B9D83C76F5B795DAD715B7559AA725B8C71BC745B7F63B3745B7F63B3765B9276BF
775BAA92CB795BA78FC97A5BB099CE7C5BA38AC77E5C866BB67F5B7054A3815B7A5EAD825B8367B4835B9176BC855BA28BC4855BA28BC4875B9E86C2
895B9F87C18A5B947BBC8C5B785DA88D5B7E63AE8E5B9982BD905B695099925B7055A0935B5E458F945B573F89965B513983975B7258A2985B8167AE
9A5B8268AE9B5B866DB09C5C947DB69E5B9882B79F5B9C87B9A15B9882B6A25B907AB2A45B8871ADA55B8D77AFA75B7D64A7A85B775EA3A95B8169A8
AB5B7E66A5AC5B856FA9AE5B8D78ABAF5B735B9CB05B7961A1B25B9481ADB45B7E68A1B55B8A76A6B65C7F6AA1B85B79649CB95B6F5896BA5C745E9A
BC5C6C5693BD5B503A79BF5B594381C05B5D4785C25B55407CC35B56417DC55B533F79C65C4A3671C75C523F77C95B796892CA5B796891CC5B6A5888
CD5B634F83CE5B5B477ED05B5D4A7ED15B5C497CD35B443266D45B3D2C5FD65B402F60D75B493769D85B453465DA5B413160DC5B3D2D5ADC5B3D2D5A
DE5C3D2D59DF5B3E3059E15B534763E25B3D3055E45C433855E65B312745E75B352A47E85B372D48EA5B362B48EB5B3E354CED5B3D334BEE5C41384E
EF5B2F2442F15B332847F25C332847F45B3D334DF55B372C4AF75B3E344EF85B3E344FF95C403550FB5B483F56FC5B483E55FE5B453B54FF5B443A53
005D9B84BE025D9982BD035D9982BD045C9D87BF065D5F4790075D69509B095C9177BE0A5C8C71BB0B5C9C83C30D5D9074BE0E5C6E53A20F5D9074BF
115DAB93CE125DA58CCC145D9477C3155CAF97D1175DAF96D2185D9D81C91A5DA88ECF1B5CAA91D01C5CAC92D11E5D6B4FA21F5D6F53A6215C694DA0
225C5D4295245D6D51A5255D65499D275D775AAE285C795BAF295D7255A92B5C7A5CB12C5D6C4FA32E5DAC92D42F5DAA90D3305DB39AD7315CB59DD8
345CB59CD8355DBDA5DC375CA488D0375DA68BD1395DB39AD83B5D8C6EC03C5D7659AE3D5D7255AA3E5C4F3488405D55398D425D5B3F93435D4E3387
455D402679465C452B7E475D41277A495D563B8F4A5D462C7F4B5D4026794D5D3F25784E5D41277A4F5C5F4497525D604498535D9275C4545DAA90D2
555CBAA2D9575D997CC9585D9B7FCA595D9A7DC95B5DAC93D25C5DAA90D15E5DA58ACE605C8D6FC1615D9274C4625D997CC7645DAA91D0655DB39AD4
675DAD94D1685DA990CF695CA287CA6B5D9679C46C5C8C70BE6D5D6B50A06F5C7155A6705C7558AA725C7D61B2745D9A7FC5755D9579C2765DA58CCA
785C9D83C5795DA087C77B5CA289C77C5CA289C77D5C9378BF7E5D795DAC805D8A6FB9815D876BB9835CA28AC5845DAB94CA865C987FBF875D947ABD
885D947ABC8A5D6F54A18C5D7358A68D5D684E9A8E5C795EAA905D573E89915C563D88935C513883945C533A85955D866CB2975D8F76B6985D8E76B6
9A5D7F65AD9B5C967FB89D5D9780B89F5D9780B79F5C9D88BAA15C927BB4A25C8A72AFA45C8A72AEA55C8971AEA75D856EACA85D866FACAA5C8169A7
AB5C826BA8AC5D7C64A5AE5D8771A9AF5D8670A8B15D7C65A2B25C917DACB35D8C78A9B55D7F69A2B65D806AA2B85D8570A3B95C7B669EBB5D79649C
BC5D8976A3BD5D806C9DBF5D614B89C05D735E95C15C5F4985C35D796597C45C604B85C65D715D90C85C675388C95D523E78CA5D6C598ACC5D7D6D93
CD5D72608DCE5D7B6B90D05D5A467DD15D564378D35D4B396ED55D4F3D70D65C443365D75D453365D95C3C2C5CDA5D3E2E5EDC5C382956DD5D3A2B58
DE5D392A57E05C4C3E63E15C4E4162E25C3C2F55E45C433855E55D3E3351E75D3B314AE85D352A47EA5D392F49EB5D3B314AEC5C3B314BEE5C41384E
F05D3E344CF15D2F2443F25D302643F45C2C2140F55D302544F75D392E4BF75D392E4BF95D413750FB5D3F3451FC5C433953FE5C413652FF5C3E3350
005E9A83BE025E9983BE035E9A84BE045E9B85BF065E5D458F075E674E99085E886DB80A5E7F64B10B5E7257A60D5E7F63B20E5E7C60AF105EA990CD
115EA88FCD135EA48ACC145EB49DD4155EB199D3175EAA90D0195EA388CD1A5EA78DCF1B5EAB91D11D5E6E52A51E5E6A4DA11F5E6A4DA1205E6D51A4
225E583D90245E896BBF255E7053A7265E785AAF285E795BB0295E6F52A72B5E6A4EA22C5E6B4EA32D5EA185CE2F5EAF94D5305EB399D8325EAA8FD3
345EBBA3DC355EB298D7365EA083CE385EA98ED3395EB096D63A5EB69DD93C5E8062B73D5E684BA03F5E54388D405E52378B415E66499E435E52378B
455E482E81465E4F3487475E51368A495E4C31854A5E4D33864B5E3C22754D5E4026794E5E482D81505E503588515E553A8E535E6A4EA1545EAF95D4
565EA58AD0575E997CC9595EA387CE5A5EA489CF5B5EAE95D35C5EA287CD5E5EA489CE605E9072C4615E997CC8635EAB91D1645EAD93D1655EB097D3
675EA78DCE685EB098D26A5E977BC56B5E8568B96C5E5E43956E5E694D9F6F5E664B9C705E7E61B3725EA78DCC735E9B81C6755E9D83C7775EA78ECB
785EA288C8795E9478C17B5E896DBA7C5E7A5EAE7D5E7458A87F5E8F74BD815E9A81C3815E9A81C3835EAA93CA845EB09ACC865E987EC0875E977EBE
895E7458A78A5E755BA58C5E6C529F8D5E6046938E5E5E4491905E604693915E6E53A0935E937BBA945E9178B8965E967EBB975E8D74B6985E856BB2
995E886FB29B5E927BB79D5E9881B99E5E9882B9A05E9D88BAA15E9B86B9A25E9983B8A45E8C75B1A55E876FADA75E836BABA85E836BA9AA5E6E559B
AB5E71589DAD5E7B63A5AE5E8D78ADAF5E8C77ACB05E8B76ABB25E9481AEB45E856FA6B55E7A63A0B65E826CA3B85E7A649FB95E8571A4BB5E806CA0
BC5E7F6A9FBE5E8370A0BF5E6E5893C05E6C5692C25E735F96C35E766295C45E644E8BC65E766394C85E644F88C95E533E79CB5E55417ACC5E705D8D
CD5E776690CF5E6C5A89D05E685686D15E665384D35E4B396ED45E513F74D65E4C3A6ED75E4A386BD85E423163DA5E382859DB5E3A2A5ADD5E3C2C5A
DE5E3B2C58E05E3D2E59E15E42335DE35E473A5EE45E4D425EE65E372B4BE65E372B4BE85E312644E95E352B48EB5E3C324BED5E423A4EEE5E42394E
F05E3F364DF15E352A48F25E291E3DF45E302644F55E322746F75E302644F85E41374FFA5E3E344FFB5E3C3150FD5E3E3350FE5E3F3451FF5E403552
005F947DBC01609078BA035F967EBC04608B72B8065F533C86075F634A9609609074BF0A5F8367B50C608467B70D607459A90E60997EC50F5FAA91CE
115FA990CE135FA98FCF145FA88FCF155FB097D31760A084CC185FAA91D11A5FB097D41B607E61B31D5F664A9D1E6063479B1F605B409321608D6FC2
2260A88DD1245F7D5FB4255F7F61B626609072C528607B5DB2295F7E60B52B5F6044982C5F7E61B52E60B197D72F5FB298D7305FB89FDA325FB197D7
3460AF94D6355FA68BD2365FA488D1375FA68AD23960B197D83A5FB298D83C5F9274C73D608769BE3E5F65489D40606A4EA342607B5DB3435F674A9F
44606B4EA3465F583C91475F5C4095495F4E33874A5F4B30844C604C32864D5F472D804F6051368A505F52378B515F553A8E53607A5EAF5460A488D0
565FA98FD257609C7FCB595FA489CF5A5FB69DD75B5FA489CF5C5FA68BD05E5FA68CCF5F5F9A7EC9615F9376C66260A489CE6460B49CD6655FAB92D1
675F9C81C9685FA98FCF695F997DC76B5F6E52A46C607053A66E607C5FB26F5F7255A770609477C3725F9376C2735F9B80C6755F987CC47660A58BCB
775F9C82C6795F9C82C67B607054A37C608A6EBB7E5FA58CC97F5FAF98CE805FA48CC881609D83C4835FAA92CA855FAB95CA865F9B83C18860664C9A
8960674D9B8B607459A78B607459A78D5F5A408D8E607156A390609076BA915F896FB692609178BA945F937ABA965F896FB49760927AB9985F957DBA
9A608E75B69B608E75B69D609179B79E5F9179B69F60947CB7A1608F78B4A3609D88BAA460947EB5A55F72599EA65F6B5298A85F6E559CAA60846CAB
AB5F745BA1AC5F7D65A6AD60836CA9B0607D65A5B1608C76ACB2608872A9B3608873A9B55F856FA6B65F826CA4B860826DA4B95F77619DBB607B659E
BC6078629CBD5F79649CBF6078639BC05F766199C25F715C95C3607D699BC45F7A6698C65F7A6796C85F756193C960796695CB5F4E3A75CC5F544079
CD5F544078CF5F705F8AD05F6F5D8AD25F645183D35F614F80D45F534075D65F534074D7604F3D71D95F433263DA60534273DB604A3969DC5F3A2A59
DE6041315FE05F352752E260483A62E25F493B61E45F504561E55F423657E760463D54E85F362C48EA5F3C324BEB5F3E344CED5F362C48EE60392F4A
EF5F3B314BF05F3B314BF260352A48F4602E2442F55F362C49F75F2E2342F85F3E344EF95F423850FA60403650FD5F423853FD5F423853FF60473E55
00618F77BA01618F77BA03618E76BA04608B72B806615A418D07617B61AD08619074BF0A608A6EBB0C618064B40C608467B70E60997EC51061A58BCD
1161A288CB1361AA90D01461A98FD01561A085CC16619C80CA1861A388CE1A61A085CA1B6164499C1D6062479A1E61593E9120618163B72161B49AD7
2261B59CD92361AD93D52561A78CD227618567BB2861795BB129618869BF2B618264B82C61AC91D52E61AE93D62F61BEA6DE3061BFA7DF3261A88CD3
3361AD92D63560AA8FD43661A589D23761A488D23961B59BDA3B619B7DCD3C609E80CE3E61775AB03F617255AA40617153A942617154AA4361785BB0
45617759AF466150358A486151368A4961553A8F4A616043984C614B30844D6142287C4E604B31854F61492F8351613F257953619A7ECA54619E81CD
5561AF95D557619C7FCC5961A589D05A61B197D65B61B299D65C61B197D65E61B39AD65F61AE94D461619B7ECA6261A58ACF6461AB91D26560AD93D2
6760B39BD56861997DC86A61775AAD6B615C40936C61684C9F6E617558AB70619073C270619073C27261A990CE7360A085C97560A389CA7661A187C9
78618064B379616B4FA07A616A4F9F7C619175C07D619C82C57F619E84C68061997FC38261B39DD08360A68EC98561967CC186619176BD8861624796
88616247968A616D52A08C617E62AF8D618266B38E619278BC90619D85C19261967DBD93618E75B99561947CBB9561947CBB9761957DBB9861947CBA
9961957DBA9B61937BB99D61A28DBF9E619D87BCA061937CB7A161876EB0A3619A84B9A4618269ADA561795FA6A760775EA1A8618A73AFA961856DAC
AB618169AAAD61866FABAE618771ABB0618A74ACB1608C76ACB261927DAFB461927EAEB5618D78ABB6608A76A9B861816BA3B961836EA4BA618A76A7
BC618672A4BD617C679EBF6078639BC061745F99C260735E96C361786399C5617B6799C6617B6798C760786595C961766393CA617D6B97CB617D6C96
CD61604B84CF60513D76D061554179D1617B6B90D3616D5B87D561624F80D6615C4A7CD76163517FD861574577DA61564475DC614D3C6CDD6152426F
DE61493968E061453562E161463763E261483963E461594E68E5614E4260E761453A56E8613C324CE961392F4AEB613E344CED60352A47EE61392F4A
EF61382D49F1613B314BF2613A304AF4612B203FF561322745F761221836F8612C2140F961352A49FA613F354FFC61473D55FD61463C55FF61483E56
0063947BBD0163947BBD03628F77BA04629981C106626047930762745AA708627A5FAD0A62896DBC0B627055A50D62997EC50E629B80C80F63A187CB
11629B7FC81362B097D31462A78DD01563A085CD1763A489CF1862A78CD01A626F54A41B625D41951C6363479B1E6263479B2062A68AD02163AD93D5
2262B79EDA2463AA8FD42562A78BD226638A6DBE2862896AC029628668BE2B62A083CE2C62A589D22E63BFA6DF2F62BCA4DE3162BCA3DE3262AF95D7
3362A487D234639F81CF3763AA8FD53762A68AD33963B49ADA3B629B7DCD3C62B89EDC3D62A488D23E629C7FCD40628869C042639B7DCE43628364BB
44626E51A6466263479C4762593D92496254398E4A625D41964C6254398D4D6253388D4E6352378C50623F257952639C80CB526263489A5462AF95D6
56629D80CD57629F83CE5862A286CF5A62B9A1DA5C62B89FD95D62B49BD75E62B79ED85F63AF96D561629F83CC6262A98ED16362A78CD06563A286CE
6762AF96D46863977AC66A626E52A56B6265499C6C62785BAE6D627659AC6F628C6FBF7062A085CA7262AE96D17462B098D27562B9A2D67662AE96D0
7862775BAC79627457A97A63A389CA7C62A78ECB7D62A88FCB7F62AA92CC8062B39DD08262A991CB8362AE97CD8462876CB78662795DAC8762634897
89626045948A63987EC18C629B82C18D62977EBF8F63987EBF90638F75BB9263A18AC39262987FBE94629A82BF96629B84BF9763937ABB99639F88C0
9A629880BC9C62A28CC09D63AA96C49F629A84BBA062967EB8A1629F89BDA3628C74B3A4629A84B9A5628F77B3A7628067ABA863846BADAA63856DAD
AB628269AAAD628C75AEAE629581B3AF62937EB1B1638E79AEB363907BAEB363907BAEB562836DA6B7627D66A2B863765E9FBA627B65A0BA627B65A0
BC637D68A0BE62806CA0BF627E699FC06278639BC16277629AC363766199C5627F6C9CC662786497C8627C6998C963796596CA62736091CC6268548B
CD63715E90CF62513D76D06257437CD262523F74D362705F89D462716089D662645281D76263517FD862614F7DDA636F6083DB636C5D80DD62544371
DE624C3B6AE063433361E1634A3A65E26243335EE462514465E562473A5EE762453958E863473C57EA62362C48EB62382E49EC62322845EE62392E49
EF632C2240F063271D3BF262382E4AF3633A304AF563312644F6632B203FF8631E1433F962312745FB623F3550FC62483E55FD62473D55FF633F3451
00648C73BA0163947BBD02649077BB05645E4591066460479407637459A70864654B9A0A637E62B00C648367B60D64A187CB0E64A288CC10649B7FC9
1164B39BD51364AE95D41464A68BD01664A287CE1763A489CF1864B097D61A645C41941B635B40931D635D41951E63664A9E2063A488D12163AD93D5
2264AE93D62364A68AD22564A68AD326638A6DBE28638C6DC329646E51A72B639779CA2C64B196D92D64B99FDD2F63BBA2DD3163C3ABE13264C0A7E0
3363B49ADA3564B398DA3664B297D93763AA8FD53964B99FDD3A64B398DA3C63AC91D63D64B096D93E64BDA4DF4064AD91D741639373C94364AB90D6
44649D7FCF46646B4EA44864482D8249644E33884A63593E934B6440257A4D6461449A4F64694CA1506465489E5164896BBF52639C80CB5463B298D8
5663AA8FD45664A487D15864B59CD95A64BDA4DD5B63B89FDA5C64C7B0E15E64C9B3E25F64C1AADE6163AF95D56264BBA3DB64649E82CC6563A286CE
6664B097D568649E83CA6964775AAD6B646E51A56C63785BAE6D647053A76F638F71C27164AC93D17264A78DCE7463AC93D07564876BB977648265B7
77648265B779648F72C17A63A389CA7C63A990CD7D64B49DD27F63B7A0D38164A38AC98264A68DCA8364A58DC884639A80C386647559A987646C50A0
89638468B58A64A890C98B64A48CC78D649C83C38F63987EBF90649379BD9264A189C393649C84C194649076BA95639980BE97649B84BF9964A993C5
9A64A893C59B64AB96C59C64A28CC19E649E87BE9F64A08ABFA164A38DBFA3639D87BBA464A28DBEA564937CB6A6648870B0A864947DB5A964917AB3
AB638C75B0AC64A18DBAAD64A28FBAB064907BB0B1649580B2B2648F7AAFB363907BAEB5647B63A3B6647A62A2B864775FA0B9647C65A2BB647A639F
BC647E68A1BD647A649FBF647A649EC0647F6AA0C264755F99C36478639AC464776299C6647A669AC7637F6D9BC964766295CB647D6B97CC64614C87
CD6468548ACF64715E8ED064645086D16475648ED26474648DD5644F3C73D6636E5E86D76448366BD9644A386CDA64473568DC644D3C6BDD64695B7D
DE6366587ADF64574772E16454446EE26356486CE464554869E5634D4062E764392C52E8643A2D51E9643C304FEB6441384EEC643F364DEE64302544
EF642C213FF164291F3DF2642C2140F4642C2240F563312644F764211736F8631E1433F9642B2140FB643B314DFC643D3150FE64372B4CFF64352A4B
00658F76BB01658E75BB03659E87C30565624895056562489507657459A808668064B40A657B5FB00B657E62B30D65A68CCE0E65A88FCF1065AE95D3
1165B29AD51265B29AD61465AB91D31666AB91D31766B096D61865B299D71A6562479B1B6565499E1D65997BCB1E65BBA3DD1F65AD92D52165B79EDB
2365B095D72465A689D32565AF94D72665795CB02866A386D12A657457AD2B659E82CE2C65B196D92E65BAA0DD2F65BFA6E03066B89EDD3265B89EDD
3366BEA5E03465BDA4DF3665B095D93865AA8ED63965B79DDC3B65AB8FD63C65AC90D73D65A88CD53F66AD91D84065B196D94165A98DD54365A98DD5
4465AA8ED646658566BD47657153AA4965442A7E4A6553378D4B654F34894D655A3E934F668466BC50657053A95265A387D15365AF94D75466BAA1DD
5665A88DD35765B297D85865B399D85965BAA1DC5B65BDA5DD5C65C6AFE15E65C0A8DE6065B9A0DA6165BBA3DB6265BBA2DB6365AA90D36565B39AD7
6665B49BD768658063B46965785BAE6B657A5DB16D65775AAE6E65A187CC6F65AB91D171659C80C972658568BA7365795CB075657A5DB076657F61B4
78658063B57965B29AD27B65AC93CF7C65B49CD37D65B39BD27F65B59ED281659276C081659276C08365977CC384657D60B186656B4F9F8765886CB8
8965A289C78A65AA92CA8C659E85C48D659E85C48F65A289C590659980C19165A28BC59365957CBE9466AA93C89566A790C697669D85C099659E87C0
9A65A089C19C668A70B69D659A82BD9E65A48EC1A065A590C1A165A48FC0A366937CB8A465957EB8A565957EB7A7659983B8A8659D88BAAA66927BB4
AB65A38FBCAC65A08CBAAE65A28FBAB065A794BCB1658E78AFB265816AA8B3658B75ADB5657F67A5B6657B63A3B7657B63A3B9657A62A1BB657A63A0
BC6578619FBE65725B9BBF657A639EC065765F9BC266826EA1C36579639BC565745E97C665715B95C8656F5993C965745F95CA65786596CC667A6796
CD655C4782CF656A568BD065766491D16574628FD3656F5D8AD46574638DD666665384D8656D5D85D8666A5984DA6565547EDB66584776DD65423161
DE656C5F7EDF6565577AE1655A4B71E3655B4E6FE4655E526FE565584B6AE765534863E865423658EA66312546EB6540374DED65302644EE65302644
EF652A1F3DF165271D3BF2652F2442F3652F2443F5652D2341F7651F1634F8651A102FF965281E3DFB653A2F4CFD653B304FFE653E3351FF653F3451
0066957DBF02679981C103678F75BC05666249960567674D9A07667D61B00867967AC40A67AD94D10B67A48ACD0D67BBA4D90E66A085CC1067AB91D2
1167AE94D41366BAA2DA1467A589D01567A88DD21766B096D618676E51A419667154A91B675F43981C678769BE1E67A68AD31F67AF95D82167C0A8E0
2266B196D82466AC90D62567B69CDC2767A589D328679173C5296660449A2A667659AF2C67B398DA2D67A78AD52F67B59ADC3067B79DDD3267BBA1DF
3367C5ADE43567B398DB3667B59ADC3867BCA3DF3967AB8FD73B67A98CD63C67BEA4E03E67BDA4E03F66AD91D84067A284D24166A082D14367B297DA
4467B59ADC4667B297DA47667759B049664D31874A66583C924C676D50A64D677B5CB34E67997ACD5067B197D95166A286D05367B197D95467AB8FD5
5566A98DD45767AE93D75866B298D85A67B398D95C67B9A0DC5D67B79EDA5E67AF94D65F66BAA2DC6067A589D16266B197D76467AE94D56566B39AD7
67669174C568668E71BF69676D50A56B668163B76C677053A86E679B7ECA6F669F84CC71667B5EB17267785AAE74678668BB75667356A976667356A9
78669173C37966BCA6D87B67AF96D17C66B098D17E67AB92CF7F67AF97D08167A58BCB82669E84C783667155A58466694E9E86667A5DAD8767A289C8
8967A68ECA8A66A087C68B669B81C38D66A189C68F679E85C49067997FC191679F86C49366977DBF9467A891C79567A790C697669D85C09867765CA7
99678065B09B67856AB49D679A83BE9E668A70B59F679077B8A1679F89BFA366937CB8A4668D75B4A6669E88BCA766A18DBDA8679F89BCA967917AB5
AB668D76B2AD678E77B2AE669B86B7AF678C75B0B1678972ADB2678B75AEB3668770ABB5677B62A4B6678771A9B8678974AAB967826BA6BB677C65A2
BC678671A6BE678B77A8BF6679629EC0677B659FC267826EA1C3678672A2C5677C689DC666735D97C866715C95C967735E95CA66725D94CC67715D92
CD66786695CE67766394D06668548AD167756391D367715F8DD46772608DD56773628DD76776668CD9666A5A84DA67766889DB67706185DD67544273
DF66635478DF674F3E6EE16740305FE367382956E467372854E5673A2C57E6664F4265E867544864EA673D3152EB66352A47ED66322746EE662D2341
EF672B203EF0662A203EF266302544F466271D3CF5672C2140F766221837F8661C1331FA672B2140FA672B2140FC66433A52FD663D3350FF66382D4C
00689D85C301689C84C30368A891CB0468755CA60568765CA90768A48BCC0868B199D20A68A68DCE0B68A48ACE0C689F83CB0E68997CC91068A186CE
1168A387CF1268AA8FD31468A488D01568AA90D41668B096D718687356AB19686D50A51B687154A91C689C7FCD1E68A083D02068BEA5DF2168BFA6E0
2268AA8ED62468AA8ED62568C0A7E12668A386D32868896ABF29687557AE2B68A285D22C689D7FD02E68AE92D82F68BBA1DF3168B59ADC3268BDA4E0
3368BBA1DF3568C0A7E23668C7AFE53768C3ABE33968AA8ED73B68AE92D93C68AE92D93D68B99FDE3F68C1A8E24068B397DB4168A284D34368AF94D9
4568B59BDC4668C2A9E247689F81D149687658AF4A686A4DA44C687C5DB44D688C6DC44E68A386D25068A386D25168A488D35368B297D95468A386D2
5668A083D05768B59BDB5968B095D85A68B398D95B68BCA3DE5C68BDA4DE5E68AC91D55F68AD92D66168AA8ED46268A589D16468C1A9DF6568B79EDA
67687D60B468686C4FA4696862469A6B686C4FA46D689C7FCB6D689C7FCB6F688668BB716862469A72689072C27368896BBF7568A78DCF7668AB92D1
7768A58BCE7968B8A1D77B68C0AADA7C68B39BD37E68A48ACC7F688D70BF8068AA92CE8268664A9B83688467B88468694D9E8668977CC38868A991CB
8968A38AC88A689478C18C689F86C68D689E84C58E689E85C590689E85C492689E85C39368AB95CA94689B82C19568A790C79768795FAA9968977EBE
9A68967DBD9C68876CB49D687C61AC9E687C60AC9F688C72B6A168977FBBA2689880BBA4689A83BBA568A591C1A7689F8ABDA8688A71B2AA688E76B3
AB688E77B3AD68856CADAE68876FAEAF68856DACB0688169AAB2688168A9B4687961A3B568644C91B668644C92B8687F68A4B9689784B1BB687F68A4
BC687A63A1BE687D66A1BF686F579AC168634D8CC268695391C4688773A3C4688773A3C668816D9FC8687A669AC968735E96CB68715C94CB68715C94
CE68746093CF686D598FD068715D90D1686C588DD368675388D4686C598AD568695688D76875658CD9686D5C86DA68716187DB68706086DD686B5B81
DE68564574E068544372E168443363E268352554E4682D1F4BE56832244FE768372952E9684C405EEA684F445DEB68372B4CEC68302544EE682D2241
EF682D2341F1682F2543F268302543F468221837F568281E3CF6682A1F3EF8681E1533FA682F2443FA682F2443FC68413751FE68403552FF683F3451
0069A48DC7026AA28AC70369A28AC8046A7C61AE0669AB93CF0769B29BD3096AC5B0DE0A69AD94D20B699E83CB0D6AB49CD70E69AF96D41069A388CF
11699D81CC126AB096D6146AAF95D61569AA8FD41669AB90D4186A573C90196A5D41961B698D6FC31C69B297D91E69A98DD51F6AA588D32169BEA5E0
226AAF94D92369B49ADB256AA88BD52769A78BD5286A7456AD2A69AA8ED72A69AA8ED72C69AC90D82E69AD91D82F6AC5ADE5316ACAB2E73269BEA5E1
346AB99EDF3469B99FDE3669CFB8E9386AC5ADE53969A78AD63B69B297DB3C69B79DDE3D69B79DDE3F69C3AAE3406AC8B0E64269AA8DD74369AD91D8
456AA789D54669BAA0DF4769BAA0DE496AA689D54A6A9A7BCF4C699576CB4D6AB196DA4F6ABFA6E15069AF94D9516AC0A7E15269BEA5E0546AB195D9
566AAA8ED65769AA8FD6586AA88BD45A69B298D95B69B499DA5D69B298D95E6AB196D85F6AAC91D66169A98ED46269A285D06469B69DDA6569A78CD2
676A7355AB68697254A96A6A795BB06A697759AE6D699678C86E6A8366B96F69694DA1716962469972698E70C373698669BB7569A388CD7769B097D3
776AAA90D1796AAE95D27B69AD94D17C6A8D70C07D69B198D27F69AF96D18069997EC58269886ABB836A6E52A4846A7E61B286698F73BF876AA289C9
886AA88FCC8A699D83C68B69A188C78D69977DC28F69957BC090699379BD916AA68EC8936AA289C694699B82C296698166B1976A9B82C1996A8D72B9
9969A088C29B69876CB59C6ABBA7CF9E699B83BEA069A28BC1A16AA38DC2A26A9E87BFA469A590C1A569B6A3C9A769A792C1A86A9A84BBAA699B85BA
AB699882B8AD69836BACAE69755BA2AF69785EA6B069876FADB2698F79B1B46A8B75AEB569745BA1B76A7A62A4B86A6A5197BA698973AABB6A7C64A3
BC698B76AABE69755D9DBF696D5598C06960498BC169584183C369594383C56A5A4485C66A56407FC76A6F5994C969766198CA69776398CC697A6698
CE6A7B6897CF69735F92D06A746192D169705C8FD36A766491D46A715F8ED5696C598AD76A6E5C8AD9696C5A86DA69695884DC696F6085DC6A614F7F
DE696B5C81DF6962527BE16A4E3D6CE369372755E469382956E56A362754E66A382955E86A3B2C56EA694E435EEB6A4F445DEC6A392D4EEE692B213F
EF692B213FF1692E2342F2692D2240F469241A38F569271D3BF6692A1F3EF769271D3BF969221837FB69332847FC693F354FFD69413752FF6A3F3451
006B957CC0016B9A81C3036BA28AC9046B7D62AF056BA188C9076BA48ACD096BCBB7E10A6BBCA5DA0B6BA388CE0D6BBAA2DA0E6BAA90D3106BA286CF
116BAF94D6126BB096D7146BB298D8156BAB91D4166B684BA0186B452B7F196B5A3E931B6BB79DDC1C6BC4ACE21E6BA98CD51F6BA78AD5216BB297DA
226BA68AD5236BAF94D9256BB79CDD276B9F82D0286B7153AA2A6BBCA2E02B6BBBA1E02C6BB89EDE2D6BBBA1E02F6BC5ACE5306BD1BAEB316BC9B1E7
346AB99EDF346BC7AFE6366BCEB7EA376BD0B9EA396BB59ADD3B6BBA9FE03C6BBAA0E03D6AC6AEE53F6BCDB6E9406BD0B9EA416BC8B0E6436BB99FDF
446BBFA5E2466BA587D5486BB99EDF496BBFA5E14A6BB195DA4B6BA284D34D6AB196DA4E6BB297DB506BB89DDD516BC1A8E2536BAF94D9546BB095D9
556AAA8ED6576BAA8DD6596BBEA5E05A6BBBA1DE5B6BAE93D85C6BB59ADB5E6BB095D8606BB095D8616BAC91D6626BA285D0646BB9A0DC666A8063B7
666B7759AE686B7557AD6A6B795BB16A6B795BB16C6BA387D06D6B9A7CCB6F6B5E4296706B7C5FB3726BA489CF736BAB90D2756BA286CD766BAA8FD1
786B9D81CB796BAB91D17B6B9477C47C6B8669B97D6B9D82C97F6B8A6DBE806B8567BA826B7356A8836B7E60B3846A7E61B2866BA389CA876BA58CCB
886BA68DCB8A6BA991CC8C6BB39CD08D6BA38BC88F6B9E85C5906A896DB9926BA38AC7936BA48CC7946B9479BF966B9278BD976A9B82C1996A8D72B9
9A6BA58EC59C6BAF99CA9D6AA48EC49E6AA791C5A06BA892C5A16BA892C4A26BA792C4A46BAD99C6A56B9880BBA76B977FBAA86BA38EC0AA6B937CB7
AB6B8A72B2AC6B8D75B3AE6B9984B8AF6B967FB6B16BA08CBAB26A9D89B8B46B907AB1B56B8770ACB66A745BA0B86A6A5197B96B735A9FBA6B654D92
BC6B745B9FBE6A6F579ABF6B624A8DC16B563F81C26B4A3576C36B543E7FC46B4C3777C66B422D6DC76B513B7BC96B5F4988CA6B5D4785CC6B725D93
CD6B796697CF6B746094D06B7F6D98D26B715E90D36B786592D46B73618FD66A6C5A8AD76B715F8CD86B614E82DA6B4D3A71DB6B5A467BDD6B736487
DE6B675780DF6B62517CE16B68597DE36B443463E46B493967E66B392A56E66B392A56E86B352650EA6B392C53EB6B4F445FED6B352A48EE6B322745
EF6B2A203EF16B271D3BF26B261C3AF36B251B39F56A271C3BF76B221837F86B201634F96B291F3DFB6B2B2140FC6B3D324DFD6B433952FF6B463C54
006C8167B2016C8066B1036CA48CCB056CA48BCC066CAF97D2076CA98FCF096DB098D50A6CBCA6DB0B6CA78DD10D6CB097D60F6CA58AD1106C9F82CE
116CAA8FD4126CBAA1DC146CB196D8156C795CAF176C5B4094196C573B901A6C8264BA1B6CB69BDC1C6CCCB6E71E6CA183D21F6C9C7ED0216DAF93D9
226CAF93D9246CC4ACE4256CBDA3E0266CB79CDE286C8163BA296D8B6DC02A6CBCA2E12C6CB89EDF2E6CB297DC2F6CB99EDF316CC5ACE5316CC5ACE5
336CD4BEED356DBFA5E3376CDBC5F0386CC0A6E3396CB99EDF3B6CC7AEE63B6CC7AEE63D6CCCB5E93E6CC8AFE7406DC6ADE6426CBFA5E2436DBAA0E0
456DC5ACE5466DBFA5E2476DAE91DA486DB89DDF4A6CB397DC4C6CA587D54D6CA183D34F6CAF93D9506CB297DB516DAF93DA536CAC90D8546CB196DA
566CAB8FD7576CA88CD6586CB99FDD5A6DB297DA5B6CB69CDC5D6CB79DDC5E6CB297D9606CB298D9616CAE93D7626CB095D8636CAA8FD5656DA98DD4
666C7E5FB6686D8163B9696C795BB16B6CA68AD16C6CAE94D56E6C8163B76F6C6A4DA2706D8163B8726CA388CF736CAC92D3756CA88DD1766D977AC8
786CA68CCF796CB79FD77A6CAC92D17C6CA88ECF7D6CA389CC7F6C8466B9806C785BAD826C7F61B4836C8466B9846C9C80C7866CAD94CF886CA48BCB
896CAF97D08A6CA990CC8B6CA48BCA8D6CA68DCA8F6DA38AC8906CA58DC8916CAE97CD936D8B6FBB946C9479BE966C9B81C2976D957BBF996DB6A1CF
9A6CA993C89B6DB29DCC9C6CA38CC49E6CA48DC49F6DA18AC2A16D9E87C0A36CA38DC2A46C9D87BFA66C9078B7A76D9077B7A86C927AB8AA6C9F89BD
AB6C9D87BBAD6C9C86BAAD6C9C86BAAF6C8E77B3B16C9D88B9B26D937CB4B36D927BB3B56C9681B4B66C917CB1B86C7E66A7B96C755D9FBB6C785FA1
BC6C695095BD6C6B5398BF6D624A8EC06C5C4588C16D594285C36C523C7DC56C4B3576C66C422D6DC76C4C3777C96D5B4585CB6C513C7ACC6C594381
CD6C5A4482CF6C5C4683D06C614C87D16C67528CD36C7E6C96D46C7B6994D66C74628FD76C655285D96C4B386FDA6C4F3C72DB6C4D3A70DC6C4E3B71
DF6C65557FE06C61517CE16C62527BE26D64557BE46D5D4D75E56C433361E76C3A2B57E86C41325CEA6C34264EEB6D4A3D5EEC6C4D435CEE6D3E354D
EF6D342947F16C2A1F3EF26C241A38F46C291E3DF56C291E3DF66C251B39F76D1F1533FA6C211736FB6D2E2342FC6C3B314DFE6D473E55FF6C493F56
006D886DB8026EA38ACA036EA38ACB046DA890CD056EA38ACD076DA88ECF096E9C80CB0A6EBBA3DA0B6EAB91D30D6EA78CD20F6EB59CD90F6DAB91D4
116DB39AD9136DB197D7146D8567BB166D604499176D51368B186E5F43981A6D8D6EC51B6DB59BDC1C6DBCA3DF1E6EB398DB1F6EB99FDE216EAB8ED8
226DB297DB246EB296DB256E9879CF276D9677CB286D8667BF296D8B6DC02B6EB99FE02C6EB79CDF2E6DB599DD2F6DB296DC306EBA9FE0326ECFB8EB
346DB99EE0356DBFA5E3366DCDB6EA386EC1A7E4396EB397DD3A6EB79CDF3C6EB79CDF3D6ECBB3E93F6ECFB7EB406ECDB5EA416EC8AFE7436EC1A8E4
456EC7AEE7456DC5ACE5476EBCA1E1496DB79CDE4A6EA284D44C6EB79CDE4D6DAE92D94E6D9F80D2506EB195DB516DAF93DA526DAF93DA546EA487D4
566EA88BD6576DB195DA586EAE92D95A6EB79DDD5B6EAF93D95D6EB095D95E6DA78BD45F6EA88CD5616EAF94D8636EC0A7E0646EB59BDB656EA88CD3
666D7659AF686E7355AB696E7658AF6B6DA285D06C6DA285D06E6D8E70C26F6E674A9F706E8668BD726EA68BD1746EA78CD1756EAC91D3766D977AC8
786EA287CE796DB299D57A6EA78CD07C6E977BC67E6E8567BB7F6D9072C2806E795CAF816E8D6FC1836EAD94D1846EA990CF866DAD94CF876DAA91CE
896EA991CD8A6EA38ACA8B6D9F84C78D6E9478C08F6EB8A2D3906EA68DCA916EA187C7936E9175BE946E9378BE966E9D84C4976E9980C1986EA58DC7
9A6EB5A0CE9B6EB29DCD9D6E9B82C09E6E987FBEA06E9D85C0A16EA18AC2A36E9C85BFA46D9981BCA56E9D86BFA76E9077B8A86D9881BBAA6E947CB8
AB6E876EB2AD6E846BAFAE6E8B73B1AF6E927BB5B16D8F78B2B26E8E76B2B36E836BACB56E826AABB66E846CABB86E9681B3B96E907AB0BB6D775EA2
BC6E826BA8BD6E685094BF6E61498EC06D60498CC16E5D4689C36E5C4588C56E4F397AC66E523C7DC76E4A3475C86D4F3979CB6E574180CC6D654F8D
CD6E5D4786CE6E594381D06E513C79D16E4F3B77D26E4C3773D56E5E4984D66D55417AD76D4D3972D86D4A376FDA6E4B386FDC6E503D74DC6E503D74
DE6E5E4B7DE06E5A4879E16D67587EE26E64547CE46D5D4D75E56D5A4B72E76E433360E86E42325EEA6E352750EB6E392B52ED6D4C4259EE6E433952
F06E372D49F16E312645F26E241A38F36E1F1533F56E281E3CF76D1F1533F86E261B3AF96E3D334CFB6D2E2342FC6E3F364FFE6E433953FF6E443A53
006F8C71BC016F8F75BE036FA38ACB046F9C81C9056FAF97D3086FB199D5096FB9A1DA0A6FBBA4DB0B6FAC92D40D6FA58AD10E6FA589D1106FB89FDB
116F9D80CD136F5C4195146F593D92156F7053A8176F553A8F186F61459B1A6F7C5DB51B6FAC90D81C6FAF93D91E70BBA1E01F6FB196DB216FA789D6
226FA689D6246FAA8DD8256F8D6FC3276F9374CA286F9F81CF296F8D6FC42B6FAD91DA2D6FB599DE2D6FB599DE2F6F8F6FC7316FBCA2E2326FC3AAE5
336FBDA3E2356FCAB2E9366FBA9FE1376FB79CE0396FC6ADE73B70AE91DB3C70BCA1E23D6FD5BEEE3F6FCAB1E9406FD0B9EC416FCCB4EA436FC3A9E5
446FC4ABE5466FC6AEE7476FC5ACE6496FAD90DA4A6FA789D74B6FB195DC4D6FB79CDF4E6FBDA3E14F6FBEA4E2516FBFA6E2536FAA8DD8546FAB8ED8
566FA88BD6576FA385D4596FB196DB5A6FB79DDD5B6FB59ADC5D6FB095DA5E6FAB8FD7606FBEA5E0616FB49ADB636FC2AAE2646FBBA2DE656F9A7CCC
666F785BB0686F6C4FA5696F6F52A86B6FAE94D76C6FC2ABE06E6F9F83CE6F6F7A5CB1706FA78CD2726FB49AD8736FB197D7756FA084CE7670AB90D3
786FB59CD77970B59CD87B6F9F83CC7C6F9F84C97E6F7A5CB07F708567BB806F7E61B4816F8D6FC1836F9D81C9856F9E83C9866FA085CA876FAB92CF
896FA186C98A6FA88ECD8B6FA288C98D6FA48BCA8E6FA68DCB906F866AB8926F8164B4936F957AC1956F8B6FBA966FA38BC7976FAA93CA986FAF99CC
9A6FB39ECE9C6F967DBF9D6F9E85C29E70B09ACBA06FAA93C7A16FAF9AC9A2709C84C0A46FA38DC2A56F9D85BFA76F846AB1A86F8E75B6AA6F977FBA
AB6F9078B6AC708066ADAE708167AEB06F917AB5B16F9781B7B26F846BADB36F846CADB56F8B74B0B76F8A73AEB76F8A73AEB96F866FABBB6F8872AB
BC6F8C76ADBD6F8068A5BF6F594186C06F503A7DC26F4F397CC36F5C4588C46F5B4486C66F533D7EC86F4F3A7AC96F523C7DCA6F4D3877CC6F543F7E
CD6F5A4483CE70614B89D06F513C79D26F46326ED370493570D46F4D3974D66F59447FD76F533F79D96F402E66DA6F4B386FDB6F4A376EDD6F4F3C72
DE705F4D7FE06F5A477AE16F604F7CE36F61517AE46F554473E66F5E5074E76F53446CE86F4A3A66EA6F392B54EB6F34274FED6F3B2E53EE6F362A4C
F06F382E49F1702F2443F26F1F1533F4702D2341F56F271D3BF76F1E1433F86F271C3BF96F3A304BFB6F3B314CFC6F413850FE6F3E3451FF6F3C3150
0070A088C702719378C30371AA91CF0470997DC706719A7ECA07708E71C20971BEA7DD0A71AE94D50C71B9A0DB0D709E81CE0E709678CA10709E81CF
1171593E9212705D41961470583C911670684BA11670684BA1187062459C19707E60B71B71B89EDF1D70BCA2E01E70BBA1E02071BA9FE02171A486D5
2271A98CD82471A88AD82571A88AD82671B59ADE2870987ACD29707E5FB72B70AB8ED92C70AA8DD92E71A183D32F716A4CA53070A284D43170B79CE0
3471C0A5E43571BEA3E33670D0B8EC3870C6ADE73971CDB5EB3A71CAB1E93C71C2A7E53D71C0A6E43E70CFB7EB4070CFB7EB4270C9B0E84370C1A7E4
4470C6ADE74671C5ABE64771C4AAE64970BBA0E14A71B296DD4C71C5ACE64D71CDB5EA4E71D6BFEE5071CBB3E95171C2A8E45370AB8ED85471BBA0E0
5671B297DC5771B195DB5871A88BD75A70A385D45B71A689D55D71A88BD65E71AE92D96071B196DA6171B89EDE6271B49ADC6471B89DDD65709C7ECE
677160439968716A4DA369717457AD6B70B298D96D71C2AAE16E70A487D16F718668BE7071B59CDA7271B79EDA7371B49BD97571B196D67671B59CD9
7771A68AD17970B59CD87B719F83CD7C708466B87D706D50A47E71896ABE80708C6EC28171A489CE8370A389CD8570A287CB8671AA90CF88719F85CA
8971A489CC8B70A990CD8C71A88FCD8D71AF97D08E718568B990708669B99171B199D093709A7FC49471A086C796709E85C59771AF99CD9871BAA5D2
9A70A188C59B71B09ACC9D70AC96CA9E71967CBEA071947ABDA171947ABCA2709C84C0A4719E86C0A5719077B9A771876DB4A871775CA8A9716B529B
AB718065AEAD716F559FAE708167AEAF717C61ABB1707C62A9B270876FAEB370775DA3B571775DA4B671785EA5B871765E9FB9708770ACBB718C76AE
BC718A74ACBE718B75ACBF71826BA7C170644C90C2716D5598C3714F387BC471543E80C6715B4486C870503A7BC9704C3677CB70543E7ECC71574181
CD71574180CF705C4684D070533E7BD271553F7CD3714B3773D47147336FD570533F7AD771412E67D871433069DA713F2C64DB70443269DD70554278
DF70625080E0705B487BE171564477E37065567DE37065567DE671605177E671605177E9703F305BEA713B2C57EB71392B55EC7133254DED71302349
EF702F2444F1702F2443F271312645F4702D2341F5712C2240F670281E3CF871211736FA7142394FFB713F354EFC71413750FD713E344FFF713F3451
00729C83C601729A80C60372AC93D10472A086CC06729376C50772876ABC0872AA90D30A72A88DD30C728769BE0D728E70C40F728D6EC410727053A8
1172563A8F1372684BA114727154AA15726C4FA516725A3E9419727B5DB41A72B297DA1B72BEA4E11D72C4ABE51E72B094DB1F72AF93DB2172B498DE
2272AF92DB2472A88AD82572AD91DB2672BCA1E228728B6DC22A728567BB2B72B296DE2C72BCA2E32E72A98CD92F72A98DD731728161BB32727D5EB8
33728464BE34729475CB3672C1A7E53772BCA1E33972C7ADE83B72C5ABE73C72BEA4E43D72C1A7E53E72C2A8E64072C1A6E54272C5ABE74372C9B0E9
4472C8AFE84672C4ABE64872AE91DB4972B498DE4A72B599DF4B72BCA1E24D72D5BFEE4F72C6ADE75072CBB3E95172CEB6EA5372B094DC5472AE91DA
5572B094DB5772B296DC5872AF93DB5A72A588D65B72A587D55D72AE92D95E72B195DB6072AE92D96172A98CD66372B196DA6472A184D265729173C5
67726C4FA568726A4DA369727658AF6B72AB8FD66C72B298D96E728768BE7072B399D97072B399D97272B197D87472B59BD97472B59BD97672B49AD8
7872A98ED27972A387CF7B728568BB7C727557AC7D728264B97F72B49BD68072A68BCF81729F83CC8372AA90D08572A98FD086729B7FC88772A287CB
8872A489CC8B72A88ECD8C72A88FCD8D728B6EBE8F72886CBA8F72886CBA9172AA91CD9372AB93CD9472AB94CD9672AD95CD9772AF98CE9972A992CA
9A72AF98CC9C72A38BC69D72A28AC59E729E86C3A0729379BDA172937ABDA372967DBDA472A48DC4A572957CBCA772947BBBA872957CBBAA729078B7
AB72957DB9AC72957DB9AE727C63A9AF727F64ACB1727E64ACB2728066ACB372775DA5B5726F559EB77270579FB8726B5299B972695096BB72866FAA
BC728B75ADBE728771AABF72826BA7C072856EA8C2728872A9C3727B64A1C47260488BC6724E3879C7724D3779C9724E3879CA72543E7FCC72493473
CD724F3978CF725C4685D072543F7DD272594481D272594481D5725A4580D672523E79D77248346FD87249356FDA723E2C64DB7238265DDD724C3970
DE72544077E0725A477BE1724D3B6FE372554374E47263537BE5725F4F78E772645678E8725D4F73EA723E2F5AEB723C2D58EC723B2D56EE7232254B
EF723A2E50F1722F2443F2722F2543F472271C3BF572291F3DF7721E1432F8721F1533F972392F49FB723E344EFC7240364FFD72433951FF723C3150
00738F74C001739F86C90374A389CD05739E83CC06747D60B307747F63B50974AD93D50A73AD93D50B749678CA0D738466BB0E73785BB00F747C5EB4
12735A3E931373694CA214737759B015737154AA177363469D1873664AA01A74BFA5E21B73C0A6E31D74B498DE1E73A78AD71F73A98CD82173BBA1E1
2273B397DD2373C2A8E52574AF92DC27749D7ED22873997ACE2A738061B92B73B296DC2C73BBA0E22D73AF92DC2F74C4AAE73073BA9FE232736B4DA6
33748465BE34738C6CC636739474CE3873BFA5E53973BBA0E23A74BBA0E33B73CAB1EA3D73C4AAE73E74CAB1EA4173C6ACE84273C9B0E94373C5ABE7
4473C0A5E54674C0A5E54873AF92DC4874B497DF4A73B296DE4B74B99EE14D73D6BFEF4F74CDB4EB4F73C8AFE85273C4AAE65373BDA3E25473B499DE
5673AE91DA5773B79CDF5873B498DD5A73B59ADD5B73AA8CD85C73B69BDE5E73BA9FDF6074B297DC6173A385D46373AA8DD76474684BA2657460449B
67747557AF6873694CA269737355AC6B74AD91D76C73AA8ED56E747B5DB46F739475C87174AC91D67273AC91D67374A88CD47573A88CD37674A386D0
7873AA8FD37973A78CD27A739476C77C748264B97D738668BD7F74AA8FD28074A88ED18273A489CE8374A084CC8473A185CC86739A7EC887749E82CA
8973A085CA8A739579C48C739D82C88D746D51A38E737053A59073A68DCC9174A086C99373B19AD09573B49DD19573B49DD19774AE97CE9873A890CA
9A73A48CC79C73AE97CC9D73A48DC79E739980C1A074987EC0A1749A81C0A273957BBDA473A38CC4A673947BBBA773947CBBA873937ABAA973967EBB
AB748F75B7AC73866BB2AD737C62A9AF74846AB0B1739179B5B2738B73B2B4738A72B1B5738971B0B674947EB5B8748D76B0BA735A4289BB74745AA1
BC747B62A6BE748068A7BF74927DB0C1738E79ADC2738C78ABC3748F7AACC574836EA5C6736B5495C774755E9BC9744F397BCB734C3677CC74503A7B
CD73442F6FCF743E2A69D073473270D1744B3674D3735D4785D4735F4986D674624C88D77466518AD8734D3A74DA733D2B63DB7434225ADD7349366E
DE7449376EE07358457AE173534075E274513E73E4735D4C79E573605079E773645679E974594A70E974594A70EB74392B56EC74463661EE73382B51
F0732D2242F173291F3DF2732D2341F4742B203FF573271C3BF673211736F87419102EF9742C2240FB733F354EFC733D324DFD73423851FF733A2E4F
00758B70BD0175A68ECE0375AD95D304749377C60575A186CE0875A286CF0975AA8FD40A75997BCC0B75A084D00D747D60B50E75785BB01075604499
117565499E137565489F147565489F16755F439A17755E419818746F51A81A75B99EE01B75BBA1E11C75CDB5EA1E749E7FD32074A081D32175AD90DB
2375B194DD2475C0A5E42574AF92DC2675B296DE2875A688D629758B6CC32B75B396DE2C74AD90DA2D74AC8EDB2F75B69AE03175B295DF3275A98BDA
3375A789D835759E7ED53675A687D938758363BE39759070CA3B74C5ABE83C75B99DE23E75C8AEE93F75CBB2EB4075CFB7ED4175C3A9E74375C4AAE7
4475BA9EE24675BEA3E44774B79BE04875B295DE4A75B295DE4B75BBA0E34D75D7C0F04F75C9B0E95075C0A5E45175C4ABE65374C4AAE65475BEA4E3
5575C1A7E45774B69BDF5875B599DE5A75BEA4E25B75C2A9E45C75BFA5E35E74AE92DA5F75A789D66175B89DDF6274AA8DD763756F51A96575795AB2
67757E60B868757C5DB569758667BE6B75A88BD56C75A488D26D757658AF6F75B49ADB7075AE93D77275AB8FD57375A589D27474A589D27775A88CD3
78758265B879758263B97B758E6FC47C748264B97E759D80CC7F74AA8FD28075AA90D28175A489CF8375AB91D284759B7FCA8675997CC888759E83C9
88759E83C98A75B9A2D78C758A6DBE8D75684C9E8F75A48BCC90759578C39175A990CD9375B8A1D49475B19AD09675997FC49775A188C89875A086C7
9975A188C79B759A80C39D758B6FBB9E758E73BC9F759075BDA1759980C0A3759980C0A4759A81C0A5749A82BFA6759980BFA8759076B9AA75856BB3
AB758D73B6AC758E75B7AE759179B8AF75937BB8B174785EA6B2758970B2B3758C74B3B575957FB7B674947EB5B875836BACB9758E77B1BB757A60A6
BC757C64A7BD75785EA4BF757B63A3C075836CA8C275927DAFC3748F7AACC4758F7AACC6758873A8C775806AA2C975493475CA754E3879CC75483272
CD754B3676CE754D3878D07545306FD1754D3876D374584280D47557427FD675624C89D7755E4884D8755A4581DA7447346DDB7538265EDD753D2B63
DE75453269E0755B477DE175564379E275564377E475554275E5754C3B6BE77565567AE975584971EA7541315EEB7541325EEC7544345FEE7534274E
F0752C2144F174261C3AF2752B213FF375251B39F575251B39F7751A112FF87419102EF9742C2240FB743F354EFC753F354EFE753F354FFF74433953
00767F65B00176AC94D10376AE96D40576987CC906768A6DBF07768C6EC20976A78CD30A76A184D00C769E81CF0D768365BB0E766F52A810777053A9
1176694CA3127661449A1476694CA316765F439A1777452A811876573B9219768F70C81B76B296DD1C76C4ABE61E769576CB1F769878CF2176A689D6
2276AB8EDA2476C2A8E62576BA9EE22676B397DF2876A282D62977B89CE22A76B093DC2D769273C92E769070CA2F76B599DF3077A587D83276B092DE
3377B497E035769878D136769F7FD53776BB9FE339768D6DC73B769474CD3B769474CD3D778263BC3F76CBB1EB4076CEB5EC4277BA9EE34377BB9FE3
4577C1A6E64676CAB0EA4876C8AEE94876C8AEE94A76C6ACE84C76C8AFE94D76D2BAEE4E77C6ADE85076C2A8E65176C6ADE85276C8AFE85476BCA1E2
5576BBA1E25776B296DD5976B093DC5A76B69BDF5B76BEA4E35D76B195DC5E77B79BDF5F76B69BDE6176A88BD762768E6FC563766649A065768666BF
67768869C16877785AB16976896AC26B76AC90D76D767E60B76D778869C16F76A88CD57176B095D97277A386D27476B297D97577AB8FD57677AB90D4
78776F51A779777E60B67A768566BC7C779E81CE7D769B7ECC7F769F83CD81769B7ECB81769B7ECB83769578C78576997CC98676A388CD8776A58ACE
8977BBA3D98B77886ABD8B769679C68D779B7FC88E76A085C990769D82C89176A78ECD9376A78DCC9476A78ECC9676A58CCA9776AD96CE9976A38AC8
9A77A48BC99C769378BF9D768F73BD9F76947ABFA0769278BEA1769379BEA3769E86C3A476A088C3A5769980BFA776785DA9A876765BA8A9767E63AE
AB76947BBAAC769981BDAE778C73B6AF778F76B7B1769C86BCB2779882BAB476886FB1B5768269AEB6768067ACB87670579DBA768D76B0BB76927CB2
BC778D76B0BE7660488EBF7662498FC176836CA7C276826BA7C3768E79ACC4767F68A5C676826CA5C7767E68A3C976634C8ECA764C3778CB76523C7D
CD763F2B6ACE76473271D0765A4483D176473271D37646326FD477523D7AD6765C4784D77658437FD87656427DDA7648356EDB763F2C65DD76332259
DE76443269E0765D497FE1775D4A7FE276523F74E476554375E67663537BE77665567BE87665577AE9765E4F74EB7641315EEC76493A64EE76372951
EF77362950F176281D3EF276261C3BF4772A1F3EF577241A38F676231937F8761D1432F9772E2342FB763F364EFC7640364FFE773F344FFF77473E55
00787A61AA0278AE95D303789D81CB0477A88ED10678876ABC0778896BBF0877B298D80A78AD92D70B78B9A0DD0D779072C80E777A5CB210786E51A7
11776E50A712787557AE14786C4FA615786548A01778563A91187750348B1A78AF92DC1B77B296DD1D789A7BCF1E78A486D71F78BEA4E421779172C8
2277AA8CDA2477C3A9E62578CFB6ED2778B497E02877B99DE22977B89CE22B789273CA2C77B599E12D78B498E02F788666C130788868C23277C5ABE9
3378A687D93578B193DF36779878D13777A788DA3978A788DA3A789D7ED33B777C5DB83D788F6ECA3F78AD90DB4078B79BE24177C0A6E64377BB9FE3
4578C2A7E74578C2A7E74878D8C1F24977CFB6ED4A78D3BBEF4B78D1B8EE4D78BFA5E54F77CAB1EA5077BDA2E45177BEA3E45277B498DF5477BCA1E3
5677B99DE15778B69AE05878B69ADF5977AC8FDA5B78B296DD5D77A183D55E78BBA0E15F78BCA1E26077C0A6E362786C4EA663787B5DB565778E6FC7
67788A6AC368787F60B96A78B69BDD6B78A78AD56D788D6EC56E78AB8FD76F78A689D47178A98DD57278AB90D77377A88CD47578B297D97677AB90D4
78786D4FA579777E60B67B78A487D17C779E81CE7D779E81CD7F77A286CF8078A387CF82779274C683778C6EC28478987BC986779E82CB8778A186CC
8977BBA3D98A787F62B48C788568BB8D78A288CB8E78A186CB90789679C59177A389CB9377A48ACB95789C81C79677A389C99778A288C99978987DC3
9A78977DC39C78997FC39C78997FC39E778F73BDA0779176BDA178997FC1A378A189C5A378A189C5A5778E73BAA6787D61AFA8789075BAA9779A81BE
AB779177B9AC778A70B5AE788C73B6AF778F76B7B0789A83BCB2789E88BDB3778F77B5B5789983BAB6778E76B3B7789079B4BA789079B2BB787F66AA
BC78745BA0BE78775EA4BF78775DA3C1776F569BC278775EA2C37872599EC5786C5498C67870589AC8788873A8C978826CA4CB785E4889CC78452F70
CD78382464CF78584282D078594383D1785F4888D378513C7AD477523D7AD677523D7AD77854407CD978493570DA7845326CDC783A2861DC783A2861
DE7847346CE07858447BE1785C497FE3784D3B70E478524073E6786B5C80E7786B5D7FE87865577BE978645579EB77443461ED7733254FEE782E214A
EF782F2249F178261B3EF277211736F378221836F577241A38F6781C1230F878261C3AF9782D2341FB783E354EFD783F354FFD783F354FFF77473E55
00797D64AD01799D83CB037A8569BA04798A6DBF06798C6FC307796E52A60879896CBF0A79A98ED50B79AF94D80D799172C80E797C5EB410797154AA
11796C4FA513795F439A14796B4EA515795C40971779563A9218795D409819799575CD1B79B99EE11D798F70C81E79C2A8E61F79C7ADE821798C6CC6
22799C7CD32479B99DE22579CDB4EC2779AE91DD2879A889DA2979AE90DD2B7AC0A4E62C798163B82D79BA9EE32F798868C330797A5BB631798969C4
3379B79AE23579A788DA3679B092DF3879A687DA397AB092DF3B799271CC3C797B5CB63D799878D03E798464BF40797455AF41799777D04379BDA1E5
4479C2A7E74579C0A5E64779D1B8EE4979D3BBEF4A79D5BEF04B79D4BCF04D79C5AAE84E79C6ACE85079C0A6E65179C0A6E65379B69AE05479BDA2E4
5579BDA2E45679B99EE25879BBA0E25979A182D55B79B497DE5D79BEA4E35E79BBA0E15F79B79CE06179694BA462796D4FA763797859B265799676CE
67798263BB68797456AE69798263BC6B79A386D46D798768BF6D7A896AC26F79A98DD67179A98DD67279AA8ED67479AC90D67579997CCC76797E60B7
78797E60B679797C5DB47A799577CA7C799D7FCE7D79A185D07F798F71C580799273C781798E70C58379A286CE85798668BB86799375C68779A287CE
89798466B98A797053A78B79886ABD8D799C80C98F799E83CA90799E83C99179A288CB93799F85C99579AA92CE9679A086C99779A68CCB9979A990CC
9979A990CC9B799378C19D79987EC39E798D71BDA079967BC0A1799C83C3A3799D84C3A479A188C4A6799379BDA7798D73BAA879957BBDAA798D73B9
AB798E75B9AD798B71B6AE79896FB5B0799D86BEB0799D86BEB279A18BBFB4799780B9B5799780B9B6799E89BCB779947EB7B9799D88BABB797A61A6
BC79745BA2BE798B74AEBF798B74AEC0797D64A7C2797960A3C3797961A3C579755C9FC6798771A9C7797C65A2C9798D78AACA798671A6CC795C4587
CD79513B7CCF79574182D079442F6FD1795B4584D3794B3674D4794F3A78D6794D3976D7794A3672D9794F3A76DA7947336EDC793F2C65DD793A2760
DE79423068DF794D3971E17957447BE279523E75E4794D3A6FE5796E5F84E77966577DE87963547AEA79625477EB795E5073EC793F305BEE79342650
EF79352750F1792B1F43F379221836F379221836F579231937F6791D1331F879281D3CFA793E344DFB793E354EFC793E354EFE793E344FFF79433953
007B7F66AE017BA288CE037A8569BA047A8B6EC0057B7559AC087A795CB0097B8466BC0A7A9E81D00B7B9576CB0C7A9273C90F7B674BA1107B7255AC
117B6B4EA5127B62459C147A6E51A9167B553991167B553991187A6E50A81A7BBDA2E41B7AB79BE01D7A9474CC1E7BBA9FE31F7BBCA0E4217BBA9EE3
227B9474CD247BAD8FDD257ABA9EE3267BAD90DD277BB79AE2297BA687DA2A7AAD8FDD2C7BB092DF2D7AA182D42F7B8E6FC7317A8F6EC9327A9574D0
337B9C7BD3357BB89CE3367BAE90DE377BAB8CDD397BA98ADC3B7BB193E03C7BA889DB3D7A8969C33E7A9878CF407A8868C2417B9675D1437B8969C3
457BB699E2467BAD8FDD477AC7ADEA497ACCB3EC4A7BB79AE24C7AC8AEEA4D7AC5ABE94E7BC9B0EB4F7BCBB1EB517BBCA1E4537AB69AE1547AB69AE0
557BBCA0E3577BB598E0587BB598E05A7BCAB1EA5B7BC7AEE95C7ABDA2E35E7AB599DF5F7B9577C9617A6749A2627B6B4DA6637B7153AC657B9C7CD2
667A8B6BC4687B8E6EC7697B8E6FC76B7BB69BDE6C7AB296DB6E7BAA8DD76F7AA88BD6717BA78AD5727A9F82D1737BA284D2757B7053A7767A8B6CC3
787B8768C0797B8668BD7A7B9476C97C7A997ACC7E7BAD92D67F7BA386D0807A8A6CBF827BB49AD8837AAA8FD3857A9779C9867B9C7FCC887A9072C5
897B7E60B58B7A8164B88B7BAD93D38D7AAA90D08E7AA388CD907BA990CF917BA187CB927BAE95D1947A977BC5967A977CC4977A9377C2997AA58BCA
9A7A997EC49B7AA48BC99C7BAD95CE9E7A9D83C5A07B997FC3A17A9D84C4A27A9F86C5A47B967CC0A57B987FC1A77A866AB5A87A947ABDAA7BA790C6
AB7A947BBCAD7B947BBBAE7B9076B9AF7B977EBCB17B8B72B6B27B8A71B0B47B866EADB57A9B84BBB67A9982B9B87A9781B8B97A9E89BBBA7A9781B7
BC7A755CA3BE7B755BA3BF7A917BB1C07B8B75AEC27B7960A4C37B7C64A6C57A6C5399C67A7C64A3C77B775FA1C97A8B77A9CA7B8772A7CC7A735C9B
CD7A6F5797CF7A6D5695D07A503B7BD17B45306FD27B4C3776D47A483371D67B493572D77B513C7AD97A4D3975DA7A47336EDB7B412E68DD7A402D66
DE7B3E2B64DF7B3B2961E17B433067E37B564279E47A503D71E67B695981E77A63527CE87B6B5C7FE97B625279EB7A605275EC7A5E5072EE7B56496B
EF7B514467F07A3A2D54F27B22173AF47A261C3AF57B261C3AF77A201735F87B2A203EF97B342A47FB7B3A304CFC7A40374FFD7A433951FF7B3E3351
007C8067B0017C9B80CA037C8467B9047C7458AA057C7054A7077C6E52A6097C8466BC0A7C997BCD0C7C7255AB0D7C7658AF0E7C684BA1107C7356AD
117C7355AC127C5F439A147C63469E157C4D3289167C51368D187C9F81D31A7CC0A6E51B7CC5ABE81C7CA587D71E7CB194DF207CB99DE2217CC0A5E6
227CB497E0247CBA9EE4257CC1A6E7267CB092DF287CBB9FE4297CB79AE22B7CB092DF2C7CB598E22E7CA688D72F7C8E6FC7307CA080D7327C7355B0
347C7859B4347C7859B4367CB497E1377CAD8EDE397CB395E13A7CBFA3E73C7CAB8CDD3D7CBA9DE43F7CA586DA407CA281D8417CA889DB437C8363BF
447CA687D7467CA484D9477CB699E2487CAC8DDD4A7CB89BE34B7CC9AFEB4D7CC8AEEB4E7CCAB0EB507CC6ACE9517CBA9EE3537CA586D9547CAF92DE
567CC0A6E6577CB99DE2587CB89CE25A7CC7ADE95B7CBCA1E35D7CBDA2E35E7CBBA0E2607C7657B0617C6E50A9627C6B4DA6647C8F6FC9657C9979D0
667C9070CA687C8767C1697C8F6FC76B7CC1A8E36C7CB59ADD6D7C8868C16F7CB59ADD717CA88BD6727CB398DB747C9D80CF757C684BA2767C8465BD
787C8769BE797CB094D87A7C997ACD7C7C9E81CF7D7CA083D07F7CA68AD2807CAA8FD4827CB89FDA837CB096D6847CAE93D5867C9375C7887C896BC0
897C7659AD8A7C9173C58B7CAF96D48D7CA58BCF8F7CAE95D2907CB198D3917CA58ACD937C8E71C1947CA287CB957CB199D2977CB098D1987CAA91CE
9A7CAD96CF9B7CAD95CE9D7CA087C79E7CA087C79F7C9B81C4A17C9C83C4A37C9B82C3A37C9B82C3A57C9A81C2A77CA28AC5A87C9E86C3A97CA089C3
AB7CB09BCAAD7C9D86C0AE7C9F88C1AF7C957CBBB17C846AAFB27C513883B37C4B337DB57C573E88B77C5F4690B87C745BA2B97C8D75B3BB7C9983B8
BC7C9E89BABE7C8870AEBF7C7359A1C17C8E78B0C27C6C5499C37C6D549AC57C8E79ADC67C8A75AAC77C6F579AC97C917DADCA7C8F7BABCB7C816BA3
CD7C755E9DCF7C755F9BD07C6D5694D17C453070D37C574180D47C483372D67C4A3573D77C56407ED87C4D3875DA7C44316CDB7C45316CDD7C3E2B65
DE7C3B2962E07C3A285FE17C3D2B62E37C513E74E47C58457AE57C544176E77C6C5D82E87C6B5C80E97C64557BEB7C605176EC7C5E4F73EE7C57496D
EF7C4E4066F17C34274EF37C1F1535F47C271C3BF57C271D3BF77C271D3CF87C2A1F3EFA7C42384FFB7C3A2F4BFC7C40374FFE7C403650FF7C3D3250
007D846BB4017E9C80CB037E7A5EB0047D6D51A3067D6D51A5077D674B9F087D775AAF0A7D7D5FB50B7D7255AB0D7E7356AD0E7E7456AD0F7D6D50A7
117D6E51A8127D5D4198147E4D3289157E482D84177E9C7CD2187DC0A6E51A7DC8AEE91B7DC0A6E61D7D9979D01E7DB497E01F7DAF91DE217EB79BE2
227EBCA0E5247DB295E0257EB598E2267DAD8EDD287DAC8EDD297DAE8FDE2B7DB598E22C7DB99DE42D7EA98ADC2F7DB294DF307E6F51AB317E6B4DA8
347D8666C2357D8867C3367D9A79D4387EAC8DDE397DAF90DF3A7DC6ABEB3C7DB99CE43D7DB193E03F7D9F7ED7407EA686DB427D9877D3437D7D5EB9
457DA181D7467E9E7ED5477DB395E1497EB598E24A7EA98ADC4C7DC8AEEB4D7DCAB0EC4E7DBEA2E6507DBCA0E5517DB093DF527DA98ADB547DB497E0
567DBCA1E4577EB79BE2587DB89CE25A7DC1A6E65B7DB093DE5D7DB397DF5E7EB79BE15F7EA586D7617E63459E637D7859B3647D8C6CC6657D896AC3
677D7E5FB8687EA789D76A7DBDA3E26A7EBA9FE16C7E8869C26E7DA78AD66F7DAA8DD8717DAB8FD8727EA88BD6737DA78AD5757E8264BB777D7B5CB4
787D8E70C2797DA98DD57A7DA083D17C7EAA8ED57D7DA387D27F7DA68AD3807DAC91D5827DB79EDA837EA68AD2857D8F71C2867D9679C8877E7F60B6
897D7457AB8A7D886ABE8B7DB097D58D7DA78DD08F7DB39AD5907DB199D4917D9B80C8937D9275C3957EA68CCD967DA68CCD977DA78ECD997DA78ECC
997DA78ECC9C7DAA92CD9D7DA087C89E7D9B81C59F7D9A80C4A17D9B81C4A27E9C82C4A47D9980C2A57DA68FC8A77DA38BC5A87DA58EC6A97D9C83C1
AB7DA088C3AC7D977FBEAE7D664C96B07E533A85B17D5A408CB27E654B96B47D644B95B57E513983B77D644B95B87E422B74B97D5B438CBB7D9179B4
BC7D9680B7BE7E8B73B0BF7D70579EC07D876FACC17D7F67A9C37E6B5299C47D8973ACC67E735A9FC77D8872A9C97D816AA5CA7D8873A8CC7E816BA4
CD7D7E68A1CE7D806BA2D07D7B659ED17D453070D37E5B4585D47E574281D67D4C3775D77D4A3573D87E412D6ADA7E402C68DB7E402D68DD7D3A2761
DE7D402E67E07E3F2D65E17D3A285FE37D513E75E47D544177E57D513F74E77D65557FE87D6C5D81E97D67587DEB7E615178ED7D5B4D71EE7D55476C
EF7D524469F17D30234AF27E31244AF37D2B2042F57D2A1F3EF67E2C2240F87D2C2140FA7D41374FFB7D3C324CFC7E3F354EFE7D403650FF7D403551
007F8A6FBB027E9376C6037F7C60B2047F6A4FA1067F5F4497077F694DA2087E6D50A50A7F8264BB0B7F7C5EB50D7F6E51A80E7F6E51A8107F7456AE
117F7052AA127F60449B147E4D3289157F53378F177E9C7CD2187EBB9FE3197FC5ABE81B7FA182D61C7F9170CB1E7FBDA2E51F7FB295E0217FB396E1
227EBCA0E5247F9575CF257FB699E2277FB79BE3287FBB9FE5297FB194E02B7EBFA3E72C7FAD8FDE2D7FB597E22F7FB193E0307F9E7FD5327F8767C3
337F7658B1347F8666C2367F9675D2387FBB9FE5397FBFA3E73B7FC4A8EA3C7FC5AAEB3E7FCAAFED3F7FB092E0407FB597E2427F9171CC437F9271CD
457FA585D9467E9E7ED5477F8A6AC6497FC1A5E84A7FBCA0E64B7FB89BE34D7FB699E24F7FBA9EE4507FB89BE3517FB699E2537FB89CE3547EAF91DE
557FA384D8577FB89BE2597FBDA1E55A7FBDA2E55B7EB497E05D7FAF92DD5E7EB79BE15F7F9B7BD1607F7D5EB8627F6B4DA7637F7A5BB4657F7A5BB4
667F8465BE687EA789D76A7FAB8ED96B7F8B6BC46C7F8C6DC66E7FA385D56F7FA486D5717FA689D6727FB499DD737FAC90D7757F9777CD777FB99FDE
787FB69BDC797FB398DB7B7FB095D97C7FB196D97E7FA588D37F7FAF94D7817FAD92D6827EB99FDB837FA78BD3857F9C7FCC867F987ACA877F7558AD
897F8365BA8A7FA488CF8C7FB49BD78D7F9173C48F7F7154A8907F7255A9917F7659AD937F6B4FA0947FAB91D0967FAD94D1977E9B7FC7987EAE96D0
9A7F9478C39B7E9F84C89D7F987DC49F7F8B6EBDA07F9478C1A17F9D84C6A37F9075BEA37F9075BEA67F7459A6A67EA48CC7A87F553B89AA7F634997
AB7F644A97AD7F553C89AD7F553C89AF7E533A86B17F684E9AB27F553C87B37F563D88B57F563E88B67F573E89B87F5E458FBA7F483179BB7F634A93
BC7F634A93BE7F8D76B2BF7E836AABC17F71589DC27F6E559BC37F785FA3C57F7E66A7C67F836CA8C77F765EA1C97F765E9FCA7F745C9DCC7F8772A7
CD7F8F7BAACF7F846FA4D07F8A76A6D27F4C3676D37F5C4686D47F6A5392D67F4E3877D77F44306ED87F3E2A67DA7F3A2762DC7F3F2B66DD7F3C2963
DE7F46326CE07F44316AE17F402D65E27E4E3B72E47E4F3C72E57F48356BE77F524073E97F6A5B80E97F6A5B80EB7F5E4E77ED7F5F5174EE7F5D5072
EF7F5B4D6EF17F372952F27F32254CF47F372C4BF57F392E4AF77F2A1F3EF87F2E2342FA7F3D334DFB7F3F354EFC7F40374FFE7F3C314EFF7F3F3451
0081846AB80180977CC80381886BBE0480684D9F05808C6FC1078060459908807256AB0A807A5CB20C808061B80D817255AC0E807456AD10807254AC
1181684BA313805D409814804C308815806649A11780AD90DB1980BDA1E41A80B69AE11B809B7CD31D80BFA4E61E80BCA0E51F80A98BDC2180BB9FE5
2280AE90DE24819979D22581A98ADC2680B092E02880BB9EE52A81AB8CDE2B80CCB2EE2C80B598E32D80B699E32F80AE8FDF3080A888DC32807A5BB6
3381AC8FDB35807354B036808767C338809D7DD53980BDA1E73A80B79AE43C80C4A8EA3E81C1A5E93F80CDB4EF4080CCB2EE4280AD8FDF4381AF90E0
45809877D245809877D248808B6AC749809B7AD44A80C3A7E94B80B99DE44D80AE90DF4E80B294E05080BA9EE45280C5ABEA5281C3A8E95481BA9EE4
5680AF91DE5781B093DF5881C6ACEA5A80C1A6E75B80BEA3E55D80A98ADA5E809A7AD15F809171CB618162459E6280684AA464807758B265807F5FB9
67809A7AD168819979D16A808D6DC66B808667C06C808868C26E80A587D66F80A587D67180AC8FD97280B69ADE73809A7BCE75808F6FC776809D7ED1
7880B79CDD7981B59BDC7A81AF93D97C80B095D97D80AD91D77F80A88BD48081AA8ED58280AD91D68380A88CD38480997BCC8680A58AD087807759AF
89817053A88A80A98ED28B818E70C48D806D50A48E8164489B908065499C91805C41939280674B9D9580A98FCF9681AB91D09780A990CF9980997DC6
9A819A7FC79C809B80C69D808E71BF9F80896DB9A0808063B3A181614696A381644999A481593F8EA680573D8CA7804E3583A9817E62B1AA806D51A0
AB816E52A1AD80674C9AAE806D52A0AF806C519EB180563D89B280513884B381614793B5806B519DB6818166B0B8807C61ABB9817C61ABBB80452E76
BC805F468FBD80866EAEBF80937DB5C0808A72AFC280685096C3806C5399C5807F67A8C6807960A4C780836BA8C98072599ECA808872A9CC807F69A4
CD80806AA3CF808874A6D0818570A4D180523D7DD3805B4585D480624C8CD68145316FD780473270D8803F2B68DA80412E6ADB80412E69DD81432F6A
DE804C3873E08144316AE18149366EE280422F67E480412F65E580453368E6814B386EE88048376AEA8062537BEB80605078ED81584971EE804E3E6A
EF805F5271F1803A2C54F280302349F480382C4DF5803C324CF7802D2241F881302644FA803C324CFB803F354EFC803D334DFD803E344EFF80413752
00827C62AF0281876ABC03828A6DC004817256A905828568BC078264489D09827154AA0A827558AE0B817E60B70C828364BC0E817154AB10815A3E95
11824C318812815B3F9714826F52AB16828E6FC71781B397DF1882B699E11A82BFA4E61B82BCA0E51C81B79BE21E81BFA4E61F82B497E12182C0A5E8
2282BC9FE52482CFB5EF2582C4A8EA2782B99CE52882B79AE42981AC8DDE2B81C5AAEB2C82C5AAEB2D82B89BE52F819373CD3081A889DD32816E50AB
3482C2A6EA35818D6DC836829A79D43882B698E43981B699E33B81C1A6E93C82BFA3E83D82B293E23F81C2A6E940827E5FBA41829675D14381AF90E0
44818E6ECA46827D5DB947828A69C649818D6CC84A81906FCC4B827B5BB74D82A889DC4F82BA9DE55081BCA0E65181BDA0E65382B89BE45482A888DB
5582BA9EE45782BDA2E65982D1B8EF5A81BFA4E65B82BB9FE45D82A98ADB5E829F7FD55F817254AE61827D5DB862828A6AC464829C7CD36582A080D5
66819F7FD568819979D16A829272CB6A81997AD06C829272CB6E82B295DD6F82B498DE7182BA9FE07281B094DB7382A78AD775826A4CA47682997ACD
7881B59BDD7982BFA6E17A82AE92D97C82A587D47D81A78AD47F82A88BD58182AB8FD68282AE93D783829879CC84828C6DC48681AA8ED487818263B9
88817C5FB48A829679C78C826044988D82573C8F8E8164489B90827E61B391817E61B39381A388CD9482A88ECF9582A98FD097829E83CA98819D82C9
9A829376C39B82967AC59C819F85C89E825238899F814C3282A1828366B7A2827C5FB0A3827A5EAEA581664B9AA782775BABA8816A4F9EAA826C51A0
AB816E52A1AD81604693AD824E3582AF82573D8AB182573D8AB2814B327EB482755AA6B581866CB2B6828267B1B7827A5FAAB9827D62ADBB82876EB0
BC81513982BD826C529CBE81917AB4C081937DB4C281836BABC3828871ADC5825D458BC6825E468CC7826D5499C982745BA0CA81846EA7CC828974A9
CD828772A7CF818D79A9D0828A76A7D1817A659CD381503A7BD481513B7BD68145316FD7824C3775D981422E6BDA81483471DB814B3673DD81432F6A
DE824D3974DF8246326CE18149366EE382402D65E481412F66E582402E64E782544277E982554376EA826B5B80EB825F4F79ED825F5076EE814C3C6A
F082473762F082473762F28130234AF38146395AF581382D4AF6822E2342F8822F2543FA823D334DFB823B314CFC823F354EFE823F354FFF82463C54
0083745AA802838568BA02838568BA04837054A705838265B908837759AF08837759AF0A837557AE0C838566BE0D836A4DA40E836C4FA70F835F439A
11834429801283583C9414837556B015837B5DB51783B498E11883AD8FDD1A83C8AEEB1B83B99DE41C83B89BE31E83B092DF2083D1B8F02183BDA1E6
2283C4A9EA2383CBB1ED2583D1B7F02783C9AEED2883BC9FE62983B699E42B83BDA0E72C83CCB2EF2E83AF90E02F83AD8EDF3083BC9FE73283BA9DE6
33837F60BA34839474CD36839373CC3883B092E03983B99CE53B83D1B7F13C83C3A7EA3D83B495E33F838E6EC740838262BE4283A686DC4383BDA0E7
4483B395E246835E409B47836F50AC49839474CD4A838363BF4C837858B44D839372CD4F83B79AE44F83B79AE45283C5AAEA5283C5AAEA54839F7ED6
5583BFA4E75783BFA3E75883C9AFEB5A83BEA3E65B83B79BE35C83BEA2E65E839473CD5F838767C161838C6CC762839271CC63839C7CD46583AC8EDC
6783CDB4EB6883C3A9E76A839A7AD26B83AE91DC6C839575CE6E83B599DE6F83B69BDF7183BCA2E27283A88BD874838F6FC774838F6FC776837A5CB4
7783A78AD67983B499DC7B839779CB7C83997ACE7D83A082D17F83AB8FD78083AE93D88183B398DA83839071C68583A487D18683B095D787839273C8
88838768BF8A839578C78C835C41958D8352378B8E836044989083A387CE91839F83CC9383AC92D29483A68BCF9683A58BCE97839C80C99983A48ACD
9A83A187CB9B83A086C99D83664B9C9E837155A79F837154A6A183694E9FA383694E9EA4837155A5A583775BABA7837C60B0A8836D51A1A983694E9D
AB83604694AC83503784AD834E3582B083664C99B1836D529FB283634995B3837055A2B5838469B2B6837F63AFB883886EB3B9837C61ABBB839078B6
BC83644A94BE836B529ABF839179B4C183927CB4C2838871AFC3838169AAC583836BAAC6837D65A6C7835C448AC8836F569CCA83735A9FCC837F69A5
CD83816AA4CF838874A7D0838570A5D2835F4888D383654E8FD583564080D683493474D783553F7ED8835A4483DA83513C79DB834F3A77DD834C3874
DE834F3A76E083402D67E183322059E2833F2D65E483402E65E5833E2C63E683453368E88348366BEA83574576EB8361517AEC8364557BEE8352426E
F08341325DF183352751F38344375CF4833B2E53F583372B4BF783312644F8832D2341FA833A304BFB833A304CFC8341374FFD833C324DFF83443A54
0085765CAB0185AB91D40284886BBD0485765AAE06854D338707855F449808847B5DB30A85684CA20B847F60B80D85684BA20E856A4DA5108563469E
11846B4DA51385684BA414846A4DA615848E6EC71685B295E01884A485D81A85BA9DE41B84BA9EE41C85AE90DF1E84B89BE41F85C2A7E92185C7ACEC
2284CFB6F02485BDA1E72585BDA1E72785C7ACEC2884BCA0E72A84AD8EDF2B84B395E22C84B99CE62E84B699E42F84B395E33185B698E43285C5A9EB
34849271CE35848D6DC83684B89BE438849574CE3984BFA2E93A85C3A7EB3B84C0A4E93D84B294E33E84BA9CE640849473CF41847D5EBA4384B598E4
4484BFA3E846847D5DB948846D4EAA48856B4CA84A857E5FBB4B849170CD4D85795AB54E84A98ADD5085C6ABEB5184BB9EE65384C1A6E85484BC9FE6
5584BC9FE65785BC9FE65885C1A5E85A85BCA0E65B84C5AAE95C859777D05E858161BC5F848868C361859372CD62858E6DC86485AC8EDC6584BCA0E4
6785C8AEEA6884B79AE16984B296DE6A85AE91DC6C84A587D76D85B093DD6F84B99DE17084B599DF7285BA9FE17385AA8CD975859475CC77849E80D2
77859676CC7985A88BD77B84A183D27C849272CA7D85A081D27F84AC90D78084B196D98184B79DDC83859576CB84848869C08684B59BDA87859F82CF
89848A6CC08A858C6DC28C846145998D8553388C8F85A387CE9085A488CF9284AE94D39284AE94D39485AE94D39584AC92D29784A489CD9884A388CC
9A84A58ACD9C856146989C8464499A9E846C50A2A0846A4FA0A184795DAEA3856A4F9FA384694E9EA6856F53A3A6846D51A1A8846F53A3A985886BBA
AB84785CABAC846F54A3AD846C519FAF84674D9AB1847C60ADB3858469B4B4847E62AFB5848064B0B6857F63AFB885A089BFB9848E76B5BB84876EB1
BC8559408ABD85543C85BF848B73B0C0848D75B2C2858E77B2C3858168ABC5858B74AFC6858C76AFC885654C93C98572599ECA847961A2CC85624A8F
CD847F68A4CF8577609FD0848570A5D185826DA4D385715999D484513B7CD684513B7BD785543E7DD8845A4483DA84533E7CDC844C3874DD854B3773
DE854F3B77E08447336DE1843E2C65E285422F68E484453269E584423066E7844B386EE88447356AEA845A4978EB8467577EED85625379EE84544470
F0843E2F5BF0843E2F5BF2843A2C55F4843B2E53F584382D4DF784322746F8852D2241F9843E354DFB8540364EFC8541374FFD843E344EFF84433853
00867C61B002868B6EC003867C60B304867E62B606864C3286078661469A0986694DA30A866A4EA40B866E50A70D866D50A70E866A4DA510868162BB
11867759B21385684BA41486B093DD1586B396E01786AD8FDE1886AC8EDC1A86C0A4E71B86B99DE41D86BA9EE51D86BA9EE52086C1A5E92186C6ABEC
2286BEA2E82486C1A5E92586B799E42686BDA1E82886C2A6EA2986BC9FE72B86B699E52C86B698E42D86CDB2F02F85B799E531869D7CD731869D7CD7
3486AE8FE035868463C036867D5EBA3886B698E53986A484DC3A86A382DA3B86BEA1E93E86C2A6EA3E86C2A6EA40868868C441867C5DB94386B395E2
4586B597E446869E7DD647868B6AC748867A5AB74A868161BE4C868060BD4D868867C44F86B092DF5086C0A4E95186A686DC5386BA9EE65486BEA2E7
5586BC9FE65786AA8BDD59869877D25A869D7DD65B869C7BD55D868566BF5E867C5DB75F868767C260868161BD62868A6AC56485AC8EDC6686A687D9
6786B396E06886BCA1E46986B093DE6B86BB9FE36C86B396DF6D86B598DF6F86BEA3E47186AA8CD97286B69ADF7386B194DC7586A082D476867758B1
77869070C979869E7FD27B86A284D37C868E6EC77E86AE92D97E86AE92D98086AC90D88186AC90D783869D7FCF85869475CA8686A183D088869375C9
89869375C68B868769BD8B868769BD8D86452B7F8E864B30849086A286CF9286AF95D59386AF95D49486AF96D49686AB92D29786A085CC98869A7EC8
9A86A086C99C86563C8D9C86563C8D9E866146989F867558AAA186785CADA2868466B8A486664A9BA586664B9BA786785CACA8868669B8AA868E72BC
AB868569B8AC868468B6AE868266B4AF86775CAAB1866F54A2B286765AA8B386785DAAB5867C60ADB6868469B2B8869F88BFB986A28CC1BB868970B3
BC86604790BD86533B84BF865D448EC0867056A0C286755BA1C386846CADC5868A72AFC686917BB2C7867C63A5C98661498FCA86644C91CC86644C90
CD868069A4CF86755D9FD0867962A0D1868873A7D3867A649ED4866C5595D6864F3A7AD786543E7ED986513C7ADA86483371DB86402C69DC864D3875
DE86513C78E086523D78E18648356FE286402D66E48649366EE6864D3A71E7865E4B7FE9865E4C7DEA86574478EB8666567EEC865F4E79EE86433363
EF86423260F185332550F2864E4165F3864F4263F5864B405AF786302544F886312645F98640364EFA8640374EFC863F354EFE86403650FF86453B54
00887C62B00187A88ED303878467BB04887256AA06874E3488078760459A098865499F0A877154AB0C888869C10D887456AE0E888263BB10889979D1
11878565BF12879171CB1487BA9FE41587C1A7E71787A687DA1988B395E11987B699E21B87BB9FE61D87BEA2E71E88B699E41F87BFA3E82187D1B7F1
2387BEA2E82487BEA2E82587AF90E12687B89AE52787C1A5EA2A87B294E32B88AE8EE12C879E7DD62E87D6BDF52F87CEB4F13087BA9CE732888E6ECA
34879676CE35879573D136877556B237879B7BD43988B597E53A878868C43B87BC9EE83E88B698E53F88B091E24088BB9EE84288A382DC4387A484DC
4488A17FDA4687BDA0E748878B6AC749878766C34A889778CE4C8861439F4D876C4DA94E886E4FAB4F877657B35287B193E15387AB8BDE5487AF91E0
5587A888DC57879D7CD659889E7DD65A878F6ECA5B879574CF5C87AE90DE5E877455B160888767C261878969C562879372CD64879A79D46688A88ADB
6788AA8CDC6887B79BE26987B497E06B87B092DD6C88AE90DD6E87B89CE16F87BFA5E57088AA8CDA7288AE91DC7388B296DE7587A487D577888A6BC4
77888A6BC47988A486D57B87A081D37C88AB8ED87D87A587D57E87B79CDD8087B094D98287AD91D883879E80D084879475CB8688B89EDC8887896AC1
8987987BC98A889D7FCE8C87886ABF8D8742287C8F87AB90D49087A68AD19288AC91D39387AD93D39488A78DD19687A88DD09788AB91D299879174C3
99888B6EBF9B874E34869D876247999E886F53A59F887C5FB1A1878567BAA2887E61B3A4877054A5A588886BBAA7878467B7A8878A6DBBAA87A991CA
AB88B29CCEAC88AF99CDAE87896DB9AF888166B1B1876D52A0B387785EA8B487795EABB588866BB4B687785DA9B7887B5FACB987AB97C5BB879078B7
BC87745AA3BD87523A83BF874C347DC087695099C2876E559CC3877E65AAC487846BACC687937EB3C8878771ABC9888771A9CA87513A7FCC87735B9E
CD88725A9DCE87755D9ED0878D78AAD287806AA2D3887C66A0D4878671A4D688513B7BD787543E7ED8874C3776DA88432F6DDB8745316FDD874C3774
DE87493571E08856417DE1874E3A74E2873F2C65E48747346CE68758457BE7875A477DE9886E5E86EA87665580EB885C4B7AEC8863527CEE87463565
EF883F2F5EF18742325EF38744365EF487554A64F587453958F787312645F888372C49F987433A50FB8840364EFC873E344EFD873D334EFF88494056
0089755BA902888B6EC003898D6FC304897C5FB306895A3F9307885C419609896C4FA50A896649A00B897558AF0D898364BD0E89AA8DD910899979D1
11887B5DB61289795AB41489B193DF1589B496E117899A7BD11889BEA2E71A88BA9DE51B88BEA2E71C88C7ACEC1E88B699E41F89CBB0EE2088CCB2EF
2289CBB1EF2388C1A5E92589BB9EE72789B698E52888BB9EE72988B79AE52B89B799E52C89B597E52E89A787DE2F89CCB1F03188B395E432899C7CD4
3389B799E635888969C636898D6CC93889A989DD3989AA89DF3B89A787DD3C89BD9FE93D88C0A4EA3F89B395E44089BEA1E94188BFA2E94389AE8EE1
44899C7AD746898363BF47899373CD4989C0A3EA4A889778CE4C89AE90DE4D896648A44F897858B54F897858B551897353B05288A888DD5489B799E4
5688AA8ADD5789B496E35889B496E35A89AE90DE5B897E5FB95C897354B05E897C5DB85F897D5EBA60898E6DCA6289A889DB6489B294E06589A98ADB
6788AA8CDC6889B396E06A89BEA2E56B89BFA4E66C89AF91DD6E89B79BE16F89AC8EDB7089AB8DDB7289B194DD7389B99DE175898768BF77899777CF
7889A385D67989A385D57A89A385D57C89B69BDE7D89A587D57F89B195DB8189A78AD68289A082D28389A689D48589A588D48688B89EDC8788A487D2
89889C7ECD8A89997BCC8C896F51A78D897154A98E897A5DAF9089AA8FD39189AD93D59388B39AD79488A78DD19688AB91D29789A58ACF99898366B6
9A887B5EB09C8964499B9D89563B8D9E896146989F8965499BA189795DAFA2898E71BFA4898E71BFA588886BBAA7898F74BEA8898468B7AA898266B5
AB89896DBBAC89876AB8AE899479BEAF899E85C3B1898B71B9B2897A5FACB489876CB5B589947BBCB7898368B2B889866BB3B9899F88C0BA89A590C2
BC89A48EC1BE896F559DBF894E367FC0885E458EC2896C529BC3897157A0C5888A72AFC6898A73AFC7898C75B0C9898B74AECA88513A80CB89563E84
CD897860A2CF89836DA7D0887A63A1D2887B64A0D3897E68A1D5897B659ED689685191D7894C3777D9893F2B6ADA89432F6DDC893D2966DC893D2966
DE884B3672DF89533F7BE188503C77E289493670E4895A467FE589635085E7895F4C81E9896A5984E9886E5E86EB8962517EEC8967577FEE89534270
F0893F2F5DF18951426BF389564A69F489493C60F588403357F6893C3050F8893B314CFA893F354EFA893F354EFC893D334DFD883E344EFF89463C55
008A6B51A0028A9275C7038A8C6FC3048A8163B8068A62479B078A5B4095098A6B4EA40A8A5E42990C8A7456AE0D8B8668BE0F8AC2A8E7108AA788DA
118BA88ADA138AA98BDA148AB093DF158AB295E1178A9474CE188BC7ACEC1A8ABC9FE61B8AB193E11C8BA98ADE1E8ABDA0E71F8AC8ADED208AC4A8EB
228ABC9FE7248AAF90E1258AB294E3268AB193E3288BB394E4298AB799E62B8AA787DE2C8BAC8CE12D8ABD9FE92F8AAF90E1308ABFA2EA328AB89AE6
348B8F6ECA358AA281DA368BA382DC388A9C7AD6398AAF8FE23B8A8464C13C8AAA8BDE3E8AB394E43F8ABD9FE9408ABEA1E9428AE3CCFC438AD1B7F3
448BB090E2468BA786DE478B9170CC498ACDB3F04A8AA181DA4C8AC5A9EC4D8A9776D04E8B7858B5508B7D5DBA518A6E4FAC538A8263BD548A9070C9
558B7656B3578A7B5BB7588A7656B25A8A9070C95B8B906FCC5C8A7859B55E8A7757B35F8A8161BD618A8363BF628BB598E2648AA889DB668AA889DB
668AA889DB688BB598E26A8AB79AE26A8AB79AE26C8ABA9EE36D8AC1A6E66F8AAD90DC708AB498DF728AB296DE748A9979D1748B9F80D3778AAC8FDA
788AAD8FDA798AAF92DB7A8AB59ADE7C8AA88BD77E8AA689D67F8AAE92D9808AB99FDF828AAB8FD8838AA588D4848AA688D4868AB195D9878AB59BDB
898A8C6DC48A8A9F81CF8C8B6B4EA48D8A7457AD8E8A7A5EB08F8A9D7FCD918AA88CD2938AAC91D4948B9577C9968AA186CE978AA58ACF988AA78CD0
9A8A6F53A69C8A6A4EA19D8A6A4EA19E8A6A4EA0A08A5D4293A18A7A5DAFA38A7F62B4A48A8A6DBDA58A9175C1A78AA78FCBA88AA086C7A98A9E84C6
AB8A9277BFAD8A7C60B0AE8A785CABAF8A7559A8B18A7459A7B28B886DB8B48B7D61AFB58A8065B0B78B856AB4B88A795EAAB98A9B84BEBA8AA48EC2
BC8AA089BFBD8AA893C3BF8A513982C08A49327BC18A462F77C48A7F66AAC48A7F66AAC68A8B74B0C78A8C75B0C98A917BB1CA8A8C75AECB8A6A5196
CD8A6C5398CE8B674F93D08A8974A9D18A8A75A9D38A836DA4D48A846FA4D68A6B5494D78A4F397AD98B3C2867DA8A483372DC8A3D2966DD8A3E2B67
DF8A503B78DF8A503B78E18B45326DE38A392660E48A55417AE68A5C4880E78A675485E88A57447AE98A604E7FEB8A63527FEC8A6B5B81EE8A4D3C6D
EF8A3B2B5BF18A5D4F72F28A57496DF48B45365FF58A3F3157F78A423950F78A423950F98B3E344EFB8A3E344EFC8A3E344EFE8A423851FF8A3E3351
008B6A519F028B8E71C4038C987BCC058B6A4FA3068B65499E088B64489E088C7557AE0A8B5C40960B8B50358C0D8B8668BE0E8BC1A7E6108CBFA4E6
118CB396E0128BA182D7148BAA8BDC168BB295DF178B9272CC188CBFA3E81A8CB89BE51B8BB598E31D8CBA9DE61E8CC0A4E91F8CC0A4E9218BB99BE6
228CAF8FE1248CB89AE6258CC0A4EA268BBDA0E8288CB99BE7298BB798E62B8CB99BE72C8CB799E62E8B9574D02F8B9E7ED6308CC0A3EB318CBEA1EA
338CBB9EE9358BB798E6368BA382DC388B8565C2398CB091E23A8BAA8BDF3C8C8564C23D8BB99CE73F8BBB9DE8408CC1A4EB418CC1A4EB438BCAAFF0
458BAA8AE0468CB89AE7478CB394E4498C906FCD4A8CC9AEEE4C8BC8ADEE4D8CC4A8EC4E8C9F7FD7508C7B5BB8518C6D4EAA538B6849A6548C6E4FAC
568C6C4EAA578C7859B5588C8060BD5A8B8C6CC65B8C8867C45C8C8565C15E8C8969C55F8C8969C5618CA080D8628CB193E1648BAC8DDE658CB193E0
668CAF91DF688CBB9FE56A8CB194E06B8CB699E26C8BBEA2E56E8BAC8EDC6F8BA485D8708CA181D6728CAB8DDB738CBA9EE2758C7B5CB5768CBA9EE2
788CAE91DB798BB599DF7A8CB295DD7C8CB499DE7D8CAC8FDA7F8BB094DB808CAC8FD9828CA385D4838CAD91D9848CAB8ED7868CB79CDD888CAD92D8
898B9576CA8A8CA88CD58C8C7C5EB28D8C7D5FB58F8C9273C7908BA78CD2918CA98DD3928CAC91D5948C997BCA968C9C7FCB978CA489CF988CA084CD
9A8C876ABA9B8C6F52A69D8B6347999E8C7053A6A08B593F90A18B6C50A2A38C8063B5A48C7154A6A58B8467B8A78C8A6DBDA88C7E61B2AA8C7D60B1
AB8B8B6FBBAC8B967CC1AE8C795DADB08B967CBFB18CA58DC7B28C947ABEB48C795EACB58C7A5EACB78B856AB4B78B856AB4B98C9076B9BB8CA089C0
BC8C9F88BFBD8BA894C3BF8B59408AC18C553D86C28B513982C38C4B337BC58B695097C68C6E549DC78B8870ADC98B8972ADCA8B826AAACC8C8069A7
CD8C79639FCF8B8A75AAD08C8D78ACD18C7D66A3D38C816BA4D48B8672A5D68C7A649DD78C654E8FD88B4C3777DA8B4A3574DB8C4A3573DC8C503B79
DE8B4E3976DF8B493571E18B45326DE38B3C2A63E48C422F69E58B624E85E68B645185E88C604D81EA8C6F5F86EB8C6F6085ED8B4F3D70EE8C3B2A5B
EF8B352555F18C5C4D72F28B54456BF48C4C3E63F58C41335AF68B423656F88B42394FF98C3E344EFA8C3F364EFC8C3A2F4CFE8B3C314EFF8C483E55
008D6A519F018D8065B3038D987ACD048D8E70C5068D63489D078D674BA1098D674AA10A8D6B4EA50C8D7154AC0D8D896AC30E8DB598E1108DB69AE2
118D9474CE138DB395E1148DB092DF158DAF91E0178DA485DA188DB99DE51A8DBDA0E71B8DAD8EE01C8DC0A4E91E8DBC9FE71F8DB89AE5208DBEA1E9
228DB496E4238DB597E5258DBB9EE8268DBC9EE8288DBA9CE7298DB99BE72B8DBC9EE92C8DBA9CE82D8DAE8FE22F8D9574D1308DBDA0EA328D9A79D4
338DB79AE5358D9775D4368DB293E4378D9574D1398D9B79D63A8DAE8EE23C8D7555B33D8D906FCD3F8DB495E5408DB799E7418DC0A3EB438DC6AAEE
458DB698E6468DB89AE7478DB192E3498D9372CF4A8D9A7AD44B8DCDB2F14D8DC8ACEE4F8D7757B4508D7253B0518D7555B2538D7F5FBC548D7D5DBA
558D8A69C7578D8766C3598D8E6DCA5A8D8F6ECB5B8D8464C05C8D8767C45E8D8A69C65F8D8969C5618DA98ADD628DB395E2638DB699E3658DB598E2
668DB091DF688DB99DE46A8DAB8DDD6A8DAB8DDD6D8DBA9EE46E8DB497E16F8DA98ADB708DAA8BDB728DB498E0738DC0A5E5758D7354AE768D9375CA
788DA688D8798DA789D87A8DB397DE7C8DC0A6E47D8DAD91DA7F8DBA9FE0808DB499DD828DAA8DD8838DA98CD7848DAB8ED8868DB195DA878DAD91D8
898DAC90D78A8DB99FDD8C8D9374C88D8D7052A98F8D8264BA908D8A6BC0918DB69CDA938DA488D0948DA68AD1968DA488CF978DA489CF988DA488CF
9A8DA388CD9B8D7B5EB29D8D6F52A69E8D8063B69F8D7A5DB0A18D634799A38D876ABCA48D8568BAA58D8164B6A78D8669BAA88D8B6EBDAA8D896CBB
AB8D8D71BDAD8D8165B5AE8D8165B5AF8D8063B3B08D8063B3B28DA189C5B38D9B82C1B58D7F63B0B68D7D61AFB88D876CB5B98D8064B0BB8D9D86BF
BC8DA48EC2BD8DA58FC2BF8DA08ABEC08D937CB6C28D543B85C38D513982C48D4D357DC68D4F377FC78D664D95C98D8F79B1CA8D8A74AECC8D7F68A7
CD8D8069A5CF8D745C9ED08D856FA8D18D8771A8D38D8570A6D48D8974A7D68D7B669ED78D6D5595D98D493474DA8D493474DC8D543F7DDD8D594382
DE8D513C7ADF8D3F2B67E18D3C2964E28D3D2A64E48D3B2861E68D655286E78D645085E88D655385E98D695785EB8D6A5A83ED8D554375EE8D3D2D5E
F08D5C4D74F18D564670F38D443560F38D443560F58D43355CF78D3F354FF88D40364EF98D3E344EFB8D3D334DFC8D3C314DFE8D483F55FF8D423853
008E604795018E8166B6038F9476CB048E987ACD058E7155AA078E6D50A6098F896AC20A8F8C6DC50B8E64489F0D8E8364BD0E8EA384D8108E9373CC
118E8061BB138EB193E0148F9777D2158E9676D0178FBC9FE7188EBDA1E71A8EB79AE51B8FB597E41D8FB597E41E8FBC9FE81F8EBA9DE7218EBC9FE8
228EBC9EE8238FBEA1EA258EC6ABEE268FC3A7EC288EC1A4EB298FD1B7F42B8FAD8EE22C8FB798E72E8EAF90E32F8E8D6CCA308FAE8EE1328E7D5DBB
338E8465C0358F9472D0368EA685DE388E8766C4398F9B79D73A8E7F5FBD3C8E8060BC3E8F7051AF3F8F7454B2408EB495E5418FBA9BE8438EC8ACEF
458EBFA2EB458FBDA0EA478FB798E6498FB394E54A8EB191E34C8E9878D24D8F9675D34E8FB698E34F8E9E7ED4518E7F5FBC538F8A69C7548E8665C3
558E7D5DBA578E8060BD588E8060BD5A8F8564C15B8E8060BD5D8F9573D15E8F9472D05F8E8A69C6618FB092E1628EC6ABEB648EC0A4E8658EBDA1E6
668FC0A4E8688FB699E3698FB395E16B8EAF92DF6D8FC1A6E86E8FB497E16F8EB599E1708EAC8DDC728EB194DE748E9E7ED3758E7859B3778FA384D6
788EA081D5798EA88AD97A8FAD90DB7C8FB99EE17D8FB79CE07F8EB89DDF808EB79CDF828EAD91D9838FC1A7E3858EB69BDD858FAE92D9888FB69CDD
898FB59ADC8A8EA88CD58C8EAF95D78D8E66499F8E8E63469C908F7E60B7918E9173C5938FA78BD2948E9D80CD968EA98ED2978EA083CD988F997CCA
9A8EA58ACF9C8F8466BB9D8F7E61B59E8E8668BBA08F7154A7A18F7558ABA38E957AC4A48E987CC5A58E987CC5A78E9175C1A88F9175C1AA8E9579C2
AB8E967BC2AC8E8F73BEAE8E8265B5AF8F9277BFB18E8467B6B28E9B82C2B38F8F74BBB58F8B6FB9B68E775BA8B88F745AA5B98E785DA9BB8F9E86C0
BC8FA089C0BD8F9F88BFBF8F896FB3C08F8E75B6C18E947DB6C38E4D357EC58F533B84C68F4F377FC78E402A71C98F745AA2CA8E8D76B0CC8E876FAB
CE8E442E73CF8F493377D08E8A75ABD18E8C77ABD38E806AA4D48F8B76A9D68E79649DD78E7E689FD88E564081DA8E4F3A79DB8E533D7CDC8E584281
DE8F543E7CE08E2D1B56E18F2E1C57E28F34225CE48E3C2963E58E59457EE68F6F5C8CE88E71608BEA8F6C5B86EB8E6F5F86ED8E473668EE8E453466
EF8E51406FF18E574871F28F3E2E5BF38F4B3B66F58E44365DF78E403550F88E3E344DF98E3F354EFB8F40364FFC8E3F354FFE8E443A53FF8F443953
0090614997019069509F02909C7FCF048F987ACD0590795DB107906B4FA50990896AC20A908566BE0B907558B00D908667C00F8FB99DE30F90B99DE3
1190BA9EE4138FA080D614908767C215908D6DC81790BDA1E71890CAAFEE1A90CAAFEE1B8FB597E41C90AF90E21E90C1A5EB2090B394E42190B495E4
2290B293E42490BA9DE82590D6BDF62790CAAFF02890C4A8ED2990C1A4EC2B909775D22C907C5CBA2E8FA483DE2F90AC8CE23090AC8CE132907353B1
33907C5CBA3490B89AE73690A381DD3890B394E53990A17FDC3A909B79D83C907152B03D908463C23F909674D240907E5EBA4290BEA0EA4390BEA0EA
4490BEA0EA4690AC8BE14790AC8BE14990AC8CE14A90A787DF4C90AB8BE14D90B192E34E909C7BD450909F7FD752906345A252906345A254908E6DCB
5590A281DB57909775D358908E6DCA5A907B5CB85B907859B55D909B7AD65E909977D45F90A180DA6190B99CE66290C8ADED6390C4A9EB6590CBB1EE
6690BFA2E76890B193E06990AF91E06B90B598E26C90B699E36D90BB9FE56F90B598E17090B79BE27290B79BE27390BA9EE375907A5BB576905E419B
7890A182D67990A587D87A90A384D77C90B498DE7D90B093DC7F90B99DE08090B99EE08190AF92DB8390B99FE08490BFA5E28690A689D68790AA8DD7
8990B99FDE8A90AC90D78C90B59ADB8D90B197D98E90A286CF90908264BA91909576CA9290B196D8948FA387D09690A589D197909679C99990A88DD1
9990A88DD19B908367B79D909173C49E907D5FB3A090785BAEA1907356A9A3909679C5A48FAA91CFA6909073C1A790886BBBA8908C70BEAA909F84C7
AB90A086C7AC908F73BFAD90886BBAAF909E84C5B0909B81C3B2907A5EADB4907A5EADB58F8B6FB9B6907A5FACB790785DA9B990775CA9BB8F9E86C0
BC909D86BFBD90967EBBBF909178B8C0908F76B6C290927BB6C38F523A83C590553D85C6904D357DC790563E86C990785EA6CB90836AAACC90826AAA
CD90755DA0CE908C77ACD090745C9CD1908973AAD3907962A1D4907E68A3D690705B94D79079639ED990543E7EDA90523D7DDC90604A89DD8F634C8B
DE905E4887E09036235FE19034225DE29044306BE4903F2C66E590614D85E78F695688E890655285EA905F4D7FEB90736489ED90423164EE904E3C6E
EF905F4F79F1904F3F6CF290463663F38F4B3B66F5904D3F62F790463C55F8903F354EF9903D334DFB9041374FFC903F354FFE90463D55FF90453B54
00917157A70291B298DA03919577CB04928669BE05917F62B607916E52A809917658B00A927356AE0C92A586D90D92AF91DE0E91A486D61092B99DE4
1192C3A8E91391A383DA14918868C315928A6AC61791C5A9EB1891CDB2EF1991C0A4E91B92A989DF1D91C1A5EB1E91C0A3EA1F91B799E62192AF90E2
2391D1B6F32492B091E32591AF8FE32691AD8EE228927050AE29919D7BD82B918564C22C916C4DAB2E927E5EBC2F91A887E03092BB9DE932917656B4
33916D4EAC3592AD8DE33691B090E43892C7ABEF3991AB8BE13B919170CE3C917E5EBC3D927F5FBC3F919B79D740919775D541919473D14392A180DB
4491B99BE84691A786DF4791AE8EE249919573D04A919A79D64B91906ECD4D92A382DB4E91A989E05091C2A5EC5191B193E05292AA8BDC54918968C6
56927959B657918B6AC859927757B45A917455B15B927555B25D919170CD5E918F6ECB5F919C7AD76192B495E36391C0A4E96491CAAFEE6591C4A8EA
6791B091E06891AC8DDE6991B092E06B92BEA2E76C92CAB0EC6E91AF91DF6F91B395E071929F7FD77291BB9FE47392A788DA75917153AD76928C6CC4
7892B295DF7991A788D97A91A283D67C91B498DF7E91AE91DB7F91BEA3E38092B296DD8191B093DC8391C8B0E78591AD91D98691AE91D98791AD91D9
89919A7BCF8A919A7BCF8B91A183D28D92B79DDD8F915C409690918567BD91919576CA9391AD92D69491A487D19691A083CE97929B7ECC9992AA8FD3
9A92A78BD19B919B80C89D918163B89E927659AD9F918264B8A1918264B8A2917C5FB2A4928163B6A591B098D2A691B69FD4A891A086C9A991AB93CE
AB91A991CCAC91A68DCAAD918E72BDB092896DBBB192896DBAB291896DB9B3928165B4B5919177BCB6929A81C1B8918E75B8B991795DABBB919981BE
BC919C84BFBD92977FBCBF91947CB9C0919078B7C2918F77B6C4915B428BC4915B428BC692573E87C7915A428AC891523A82CA91856DADCC91826AAA
CE92755C9FCF91594285D0928F7AAED1918B75ABD392937FAED4926B5296D6916E5895D79177609DD991533D7EDA914F3979DB92523C7CDD915D4786
DE91614B8AE09266508DE1925B4582E29147336EE49145326CE591624D86E792614D85E89257437AEA91604D80EB926F5E87EC91594778EE9249386A
F092605078F191544370F2914C3B69F391483864F5914F4264F791463B56F89141384FF9913B304CFA923E344EFC913D324EFD91413751FF92453B54
00937C61B101937B60B003938D70C404938C6EC306936C50A60793674BA10993694DA40A927356AE0C938B6CC50C92A586D90E939374CC1093AD8FDE
1193C2A7E913939878D114938B6BC71693A889DD1793D4BAF31892D1B7F21A93B597E51B92A989DF1C93B395E41D93B597E51F93C5A9ED2192AF90E2
2293C0A2EB2493A584DE2593A17FDB26937B5BB928936C4DAA29937555B32B927252B02C926C4DAA2E937353B12F939775D43093A685DF32939D7BD9
3393916FCE3492906FCE3693AA89E138939B7AD53992C5A8EE3A93A382DC3C93C2A5ED3E927152B03F936F50AE40929371D041937B5BB94392A180DB
4593AE8EE34593AE8EE34793B393E54892A482DD4A92A888E04B939A78D54D939A78D74E93A281DB4F93B495E551939373CE5393B89AE654938C6CC6
55927556B357937D5DBA59927757B459937B5BB95B937E5DBB5D938C6BC85E938565C25F939F7ED96193B193E26293C3A7EB6492C6ABEC6593CFB5F0
6793B699E46893AB8CDE6A92AC8DDE6B92BEA2E76C93CAB0ED6D93B99DE46F93A889DC71929F7FD77293A98ADB74939071CA74928464BF76937C5DB7
7793C2A7E77993BCA0E37A93AD8FDC7C93A384D77D939D7DD37F93A485D78093A788D88293BA9FE18393C1A7E48492C6ADE68692B094DB8792A688D5
8992B59ADD8A93B89DDE8C93BCA3E08D93C4ABE38F936F52A690938566BC9293B69CDB9292B79DDB9492AB8FD59693B096D797929B7ECC98939E81CD
9A93A88DD29B93A58ACF9D936F52A69E93795CB0A0936B4FA2A1937154A8A3938466B9A3938466B9A593AC93D0A793A187CAA8939578C4AA939074C1
AB939377C2AC92AC94CDAE939C82C5AF938B6FBBB193876AB9B2928F73BDB493866AB7B5939B82C2B6939379BDB893977EBEB9938367B3BA938A6FB7
BC93A18AC2BE939279B9BF939078B8C0939077B7C2938C73B5C393886FB2C493624892C692573E87C7935D458DC992755BA4CA93684F95CC93866EAC
CD927E66A7CF936A5395D0938F7AADD2938C77ACD3938B76ABD493725A9DD5937860A0D793765F9DD893513B7DDA934C3777DC9355407FDD935C4685
DE93604A89E093705B94E1935F4987E2934F3B77E493533E79E69355417BE79356427BE89349366EE9935D4A80EB936C5B86EC9365547FEE93473668
F092605078F0936B5D7EF29352426EF493504268F593514466F692483B5EF793473C58F9933C314DFB9240364FFC933F354FFD93443A52FF93433953
0095745AAA02948E72C402948E72C40494987BCD0694795CB207956C4FA60994674AA10A9564489F0B94795BB40D94AB8DDC0E949575CE0F949877D2
1194BB9EE51294C0A4E814949675D215949B7AD51794C6ABEC1994BEA2E91A94B89BE61B94B799E61C94B79AE61E94BD9FE91F95C5A9ED2194BEA1EA
2294B394E524949A78D725948564C226955D3F9C28946345A22A946647A42B9460419F2C94593B982D947051AF2F947A5AB830949B79D832949675D3
3395A07EDB3594A482DE3695A786DE38949674D239948867C63A949371D03C94B99BE83D94C9ADF13F95CCB0F340948261BF41958968C743948A69C8
44948B6AC74694C1A4ED4794B697E74994A281DD4A95AD8CE24B94A381DD4D948E6DC94F94A685DE5094AB8AE15194B798E75294B798E75494BB9EE9
5594BEA1EA57948C6CC558947959B65A958D6CCA5B947959B65D948766C45E948F6ECA6094AE8EE16194BFA3E96394BFA3E96494C7ABED6594CBB1EF
6794B89BE56894B294E26994BFA3E86B94B99CE56C94C3A8EA6D94C0A4E86F94AE90DF7194A484D97294A586DA7394B496E175948969C37794B699E1
7894AE90DD7994AD90DB7A948162BB7C95B497DF7E94A081D57E94A081D58094A789D88194A182D58394BDA2E28494C1A8E48694B195DB88949272CB
8994B398DC8A94AA8ED78B94AB8FD88D94B499DB8F947B5DB290948364BB91949475CA9394B59BDB9494AF95D79695AD92D69794B298D89995AB90D4
9A94A589D09C948365B99D947D5FB49F947255A99F947255A9A1946B4FA2A2947A5DB0A494A78DCEA5949D81C9A794A288CBA8949C81C8A9949B80C7
AB949B80C6AC949E83C7AE94AB92CCAF94AB93CCB0948F74BEB294775BABB3948063B3B594896DB9B6958569B6B7958B70B9B994A089C3BA948E74B9
BC949E87C1BE95947BBBBF949279B9C0949178B8C1948D74B6C394937BB8C594573F88C694584089C895674D96C9946A5099CA9470569FCC948972AE
CD94846DABCF947962A1D0947961A1D194947FB0D3948A74AAD5958671A7D694654F8DD7946C5495D894483374DA94483373DB94564081DD945F4989
DE94654F8EDF947A669AE194594481E2954D3875E49457437EE69459447EE794513E77E89445326AEA946A5987EB946B5A86ED944A386CEE95423164
EF95534173F19465577AF2944F3F6CF494584A6CF5944F4165F794463B58F8943E344EF9943A2F4CFA9440364FFC95413750FD943F3550FF94423752
0096765CAC0195755BAA0396886BBF04959476C90695795CB207956C4FA6089652378D0A9564489F0B967F61B90D96AB8DDD0E96AA8CDD10969272CC
1196BFA4E81395A281DA1496A281DA1596A07FDA1795BB9EE71996BEA1E91A95B697E51B96B89BE71D95AD8EE21E95C2A6EC2096C7ABEF2196A989E0
2296AB8BE123968B6AC825967455B326955D3F9C28964F328F2996492C892A96492C892C9660419F2E956D4EAC2F955F409E30957555B431957959B7
3395A07EDB35968766C53695A786DE37958968C739958968C73B967B5BBA3C958262BE3D969978D43F96AD8DE34096B99AE842968A69C843959674D3
4495A281DC4696CBAFF14795C6AAEF4995AD8DE34A969C79D84C96B697E74C95B798E84E969372CE50959977D55195AF8FE35396B89AE85495A483DC
5696C1A4EB5795C1A4EB5896BD9FE95996C2A5EC5B96C1A5EB5D95AD8DE05E96C5A9ED6096D8BFF66196C9AEEE6296C6AAED6396D6BDF56595C4A8EB
6696BA9DE76895B99CE56A96B294E26B95B598E36C96B99CE56E96AF90E06F95B294E17095AC8DDE7296AF91DF7396A383D975969878D17695A486D7
7796B599E17996AA8CDC7B96B79BE17C95B497DF7E96AB8DDB7F96A687D88196A788D88195A384D68396BCA2E28495B499DE8695A789D787959677CE
88958F6FC88A96AA8DD88C96A386D48D96AD91D98F957B5EB190958667BE9296AB90D59295B398DA9495B59BDA9595B096D89796A78BD39995AB90D4
9A96B69DD99B96AE94D59D957D5FB49E966F52A6A0966E52A6A1967255A9A296886ABEA4958163B6A595886ABDA7967E60B3A8958366B8A9967054A6
AB95AA92CEAD969B80C6AD959B80C5AF96997EC4B095A88FCAB2958063B3B495876BB8B495876BB8B6958569B6B8968366B4B9958469B4BB96A58EC5
BC959E87C1BD969C85C0BE95947BBBC196967EBBC295977FBAC3968B72B4C4968B72B4C696523A83C7955C438CC996573F87CA956F569ECC959681B5
CD958F79B1CF96624A8ED0968D78ADD1968F7AAFD3958974AAD495674F93D696725C98D7956C5596D9955D4788DA96493475DC96564080DD965E4888
DE956C5593E09666508EE195543F7DE395503B77E4964C3873E5954C3872E69558437EE99555427AE996544179EB956C5B87ED964B396DEE964E3C70
EF96503F71F1963B2B5BF295463564F49554466BF596584B6AF6954D4161F8963E344EF9963A2F4CFB953E344EFC963F354FFE95413752FF96443953
00977459A90297775CAC0397896CC004979274C80597AE92DB07976C50A609974F358B0A9762469D0B977B5DB60C977557B00E97AF91DF10979878D2
1197B699E31297C4A9EB1497A281DA1597A07FD91797B496E41897B99BE71A97C4A8EC1B97C4A8ED1D97B799E61E97C7ABEF1F97D9C0F82197B191E4
2297B596E624977B5BB925977353B1279754369328975033902997472A862B974E308D2C975739972E976445A32F976445A33097583A9832975F409E
33976546A435978867C636978463C238978161C039978261C13A978665C43C979C7AD93D978B6AC93F97B99AE94097B394E54197B494E543978C6ACA
44978E6CCC4697B596E74797C5A9EE4997C4A6EE4A97B495E64B978C6BCA4D97AC8CE24E97A787DE50978E6DCB51978666C352979473CF5497B798E7
5597B292E55797B798E75897C1A4EC5A97B496E55B97C8ACEF5C97BFA2EA5E97D1B7F36097D0B6F26197CAAEEF6397D0B6F26497BB9DE76597C4A8EC
6797BA9DE76897C9AEEE6997BC9FE76B97BA9DE66C97B699E46D97AE8FDF6F97AB8CDE7097AF91E07297AA8BDD7397A180D87597A98ADC7697A687DA
7797B89CE37997B193DF7A97BFA4E67C97B99DE27E97AC8EDB7F97AA8CDA8097A789D98197A384D68397AD8FDB8497B498DE8697A98CD88797A283D4
8997A78AD78B97AF93DA8C97AC8FD88D97B094DA8F97A185D090977557AE91978465BD9397A78BD49497A78AD49697A78AD39797A386D19897AF95D7
9A97A98ED39B97A589D19D978A6BC09E978264B9A0977356AAA1977457ABA3978E70C2A497B097D3A5979B80C8A7978063B3A8976F53A4A997674C9E
AB977659ABAC978B6EBCAE97A48BCAAF97A187C8B197AB93CCB297A991CBB397AC94CCB5978569B6B6978E73BBB897957BBEBA978F74BBBB97866BB5
BC977E63AEBD97886DB5BF97A08AC1C1979880BCC1979880BCC4979179B7C597886FB0C6978972AEC7978A73AFC997624991CB977B61A7CC978C75B0
CD97947EB3CE977960A4D0978974AAD1979581B2D3978973AAD4976F579CD597806AA5D797685192D99760488BDA974F397ADC975C4686DD97634C8C
DE976F5996E0976C5692E197644E8CE29756417EE4974A3672E697523E78E79749366FE8974A366FEA9776668EEB9775658CEC97685883EE97412F63
EF97524072F197463566F297413160F397443461F5975B4F6CF6975A4F68F897423850F9973B314DFB973B314DFC97433951FE97443A53FF97443A53
00998065B60299896DBE03988467BA04988C6FC405989C7ED207986C4FA6089863479E0A9851368D0C988566BF0D999475CD0F99C1A6E91098AC8EDE
1199C3A7EA1399B496E314999877D316988061BD1799B091E21898B091E31A99D1B7F31B99C3A7EC1C98BEA1EA1E99B192E41F99B697E72099AC8BE2
2298AD8DE224987D5DBB25987858B62699694AA827996A4BA92998492C892B985335922C985436942E985537942F996142A030996142A031986445A3
3398694AA834986647A636987959B738986C4DAC39987253B13A996C4DAB3C998F6DCD3E989E7CDA3F98C0A2ED4098C6A9F042999B79D643988968C7
44999E7CDC46998E6DCC48997C5DB948997C5DB94A98B798E84B98A584DE4D999270D04F99C0A3EC4F99C0A3EC52987B5BB95398B192E15498A382DB
5698A988E05799B597E55899B596E65A98C1A4EC5B98AA8AE05C98A988E05E98B89AE76099DBC2F86198E0C8FA6298DBC2F76498BEA1E96599C4A8EC
6699BFA3E96899BB9DE76998BDA0E86B98BB9FE76C99A282D96E98B395E26F98B598E37098B89AE47299BEA1E77498AE8FDE7598AB8CDD7699B597E2
7898C1A6E77999B295E07A98C3A8E87C99AF91DE7D98B498E07F99A688D98099A485D78198A384D68398AC8FDB8599A485D68698AC8FDA8798A789D7
8998B296DC8A99AB8ED98C99A98CD78D98B195DA8E99A689D590997A5CB391999273CA9298A689D49499BCA3DF9598AD92D79799A387D298989E81CD
9A98A387D09C99A88CD29D99896BC09F986E52A6A0986F52A6A1996E51A5A3988C6EC1A498A68BCFA599AD93D2A698AA90D0A8989F84CAA9989174C2
AB986D51A3AD987F62B3AE999E84C7AF988164B4B1998F73BEB299A38AC8B399A890CAB598876AB9B7988D72BBB8997F63B2B9997C60AEBB987F63B0
BC997D62AFBE99987FBDBF99A892C5C099A089C1C2989881BCC398957DBAC498957DB9C6998970B2C7999179B6C9985A418ACB987A61A6CC989F8BBA
CD988E77B1CF98765F9ED0985F478DD1998C77ADD3998B75ACD49970579DD599917DAED799644C8FD899442F71DA98574182DB99674F91DD98664F8F
DE98675090E099705A95E1986E5993E2985A4582E4984B3773E598503B76E79848346EE99855417AE9995D4981EB9874638BEC98655481EE983F2E62
F098493869F098493869F298433362F49954456CF59956486AF6985B5069F8983D324EF9983C314DFB993C324EFC99403651FD99453B54FF98443A54
009A9478C9029A8F73C4039A795EB0049A896CC0069A9D7FD2079A7154AA099A5D41980A994C32880B9A5F439A0D9A8667C00E9A9878D2109AC2A6E9
119ACAAFEE139AB597E4149A9675D116999273CB1799B091E2199ABFA2EA1A9ACBAFF01B9AC4A8ED1D9AB99BE81E9AA483DD209AB99BE9209AB99BE9
239A906FCE239A906FCE259A7050AE269A7656B4289A7050AE2A9A583A982B995134912C994D2F8D2D9A472A872F9A5E409E309A5E409E319A583A98
33996647A6359A5B3D9B369A6445A3389A6647A5399A6A4BAA3A9A6243A13C9A8A68C83D9A8E6CCC3F9A8766C6409AAC8BE2429AB090E4439A9473CF
459A9B79D8469A9573D3479A906ECE499AA281DD4A9ABD9FEB4C9ABC9EEB4D9AB393E64E9A9371D14F9AB697E7519AA07EDC539AAF90E3549A916FCE
559A9D7BD7569A8F6ECD599AAB8BE1599AAB8BE15B99B799E75D9ABFA2EB5E9AC1A5EC609AD4BAF5619AD4BAF5639AB89AE6639AB89AE6659AAE8FE1
679AC4A8EC689AA07FD96A9AAC8DE06B9AA686DD6C9AA989DE6D9AA585DB6F9ABFA2E8719AC3A8EA729AC2A6E9739AC0A4E8759AB597E2769AB597E2
789AB395E1799AAB8DDD7A9AD0B7EF7C9AB396E07D9AA889DA7E9AA788D9809AA081D6829AB497DF839AB194DD849AAB8EDA869AA98BD98799A789D7
899AB79CDF8A9AAC8FD98C9A9E80D28D9AA385D48E9AAE92D9909A7E5FB7919A997ACD939AC1A9E2949AB89FDD959AB095D8979AA589D2999A7F61B7
999A7F61B79C9AB89FDA9D99896BC09F9A7F61B69F9A7F61B6A19A6C4FA4A39A8566BBA49AAC93D2A59AA88ED0A79AB198D3A89AAE95D1AA9AB49DD4
AB9AAA91CFAD9AA288CAAE999E84C7B09A9277C0B09A9277C0B29A7458A8B49A8F74BDB59AA992CAB69AA48CC7B89A8367B4BA9A7A5FACBB9A9379BD
BC997D62AFBD998065B1BF9AA690C4C09AA38CC2C19A9A82BDC39A947CB9C59A8C73B5C69A866DB1C79A8970B2C99A7157A0CB9A775DA4CC9A937DB4
CD9A9680B5CE9A927CB2D09A624A8ED29A8A74ACD39A8871AAD59A8D78ACD59A8D78ACD79A543D80D99A5E478ADA99564082DB9A674F91DD9A735D99
DF9A634D8CDF9A634D8CE19A725C95E39A4D3976E49A483470E69A493670E79A523E78E899544079EA9974638DEB9A867895EC99695884EE9A4F3C71
EF9A564476F19A594975F29A615377F49A584A6EF59A544669F79A4C405DF89A403650F99A3D324EFB9A3D334EFC9A443A53FE9A392D4EFF99463C55
009B7F64B5029B755AAB039B7258A9049B8D6FC4069BA588D7079B6A4EA4099B5F43990A9B4D32890B9B5B3F970D9B7E5FB90E9C8869C3109BBB9EE6
119CB799E4139BB193E2149C9171CD159C9D7CD8179BBA9DE8189BB495E51A9CCFB4F31B9BC5A9EE1C9BC6AAEE1E9BB596E61F9BAF8FE3219BAD8DE3
229B9675D3239C7354B2259B7455B3269B7E5DBC289B6A4AA9299B593B992B9C5A3C9A2C9B5235922D9B4F328F2F9B5C3E9C309B503290329B442885
339C4C2F8D359B5B3D9B379B5D3E9C379B5D3E9C399B6748A73A9B5D3E9C3C9C7252B13D9B8261C13F9B8766C6409B8867C7429BB192E4439C8B6BC8
459B8B6AC9469B9B79D9479B8564C4499B9D7CD94A9B9574D24B9BB99AE94C9BB99AEA4E9CC3A6EE509CB596E7519CA280DC539BCAAEF1549BC4A8EE
559BBC9EEA579CB798E8589CAE8EE25A9C9271CF5B9BB293E55D9BB899E75E9BB799E7609BC9ADEF619BC5A8ED629BB799E6649CBA9CE8659BBB9DE8
679BB495E4689BB496E46A9BAD8EE06B9BBA9CE66C9BBB9DE76E9BAD8EE06F9BBB9EE6719BB89BE5729BBDA1E7739BC3A8EA759CBA9DE5769CB395E1
789CB79AE3799CB89CE37A9CC1A6E87C9BBCA0E47D9BA282D77F9BA788D9809B9E7ED5829CB69AE1839BB093DD849BAF92DC869BB397DE879BAF92DB
899BAD91DA8B9B9A7AD08C9BA082D38D9CB89DDF8E9CA88CD4909C795BB2919BA082D1939CB195DA949BB89EDD969BAC90D6979BAB90D6989B795BB2
9A9B9172C79B9BA387D19D9BA285CF9E9B9274C6A09B9275C6A19B7557ACA29B684B9FA49C795CB0A59C795CAFA79BA98FCFA89BA288CCAA9BB7A0D5
AB9BB097D1AD9B9478C3AE9B977CC4AF9B967AC3B19BA88FCBB29CAA92CCB39B9D83C4B59CA38BC8B79B957AC0B89B8569B6B99B6A4F9DBA9B785CAA
BC9C9076BBBD9B8B70B7BF9B977EBDC09BA58EC3C29C9B84BEC39B977FBBC59B9179B7C69B9078B6C79C957DB8C99C684E98CA9B644B94CC9C9680B6
CD9C9C87B8CE9B927CB3D09B6B5496D29C8D77AED39C866FA9D59B8A75AAD59B8A75AAD79C5F488BD89B432E70DA9B4A3476DC9B6F5897DD9C725C99
DE9B685191DF9B675090E19B725D96E39C523D7AE49C483470E59B402D68E79C56427CE99B72608DE99B72608DEB9B887A96EC9B7B6C8EEE9C665581
EF9B62517CF19C605079F39B5E4F74F39B5E4F74F59B5B4F6DF79B4F445EF89B3D324EFA9B3E344FFA9B3E344FFC9B413652FE9C342949FF9C3A2E4E
009D8A6EBF019D8B6FC1039D9073C5049D755AAD069D9A7CD1079C7E61B7099D5D42980A9C4D33890B9C63469E0D9C8263BC0F9CA080D80F9DB598E3
119DB496E3139D9A79D5149D9575D0159C9D7CD8179DB192E3189DD0B6F31A9CCFB4F31B9DBA9CE91D9CB89AE81E9DAA89E11F9DAD8CE2219D9170CE
229D7A5AB8249D7252B0259D7A5AB9279D6748A6289D5739972A9D6243A12A9D6243A12C9D6143A12D9C4E308E2F9C5D3E9D309D6143A1319D5C3D9B
339D482B89349D513492369D5B3C9B379D583A98399D583A983B9D5F419F3B9C6344A23D9D7E5DBD3F9D916FCF409D7B5BBA419D8766C5439C8B6BC8
449CB99AEA469D9A78D8479D9D7ADA499D9876D64A9DAF8EE44C9DA786E04D9DC4A7EF4E9CC3A6EE4F9C906FCC519DC0A2EC539DAA88E2549CCEB3F4
569DBEA0EC579DC5A8EF589DBEA0EB5A9D8867C55B9CA482DD5C9D8867C55E9D7555B3609DAF8FE3619DBEA0EA629CBFA2EB649DAF90E2659DBEA1EA
669DBFA2EA689CB091E26A9DBC9FE86B9DBDA0E86C9DC2A5EA6D9DCAAFEE6F9DB99CE6719DAA8BDE729DB193E1749CC2A6E9759DBB9FE6769DB598E3
789DA585DA799DB597E27A9DBCA0E57C9CCAB0EC7D9CAE90DD7F9DB598E1819DB79BE1829DBA9FE3839DBEA3E4859DBDA2E3869DBEA3E3879CB599DF
899DAB8DD98A9DA688D78C9DAC8FD98D9DB599DD8E9DA68AD3909C795BB2929DB297DB939DAD91D8949CAC90D7969DAE92D8979DAC90D6999DA88CD4
9A9CAD92D69B9DA285D09C9DA083CF9E9DC0A8DE9F9D9678C9A19D9072C4A39D694DA1A49D7356AAA59C795CAFA79D785AAEA89D7A5DB0A99D8F71C1
AB9CAA91CFAC9D8C6FBEAD9D9E84C8B09C9074C0B19D997EC4B29CAA92CCB39DB099CFB59D9E84C5B69D997FC2B89C987EC1B99C8266B3BA9C785CAB
BC9D967DBEBD9D886CB7BF9D957CBCC09DA38CC3C19D9B83BEC39D9E87BFC59C9179B7C69D947CB8C79D8D74B4C99D624992CB9C775DA6CC9D957FB6
CD9C9C87B8CF9D7961A3D09D685095D29D8770ABD39D7860A0D49D785FA2D69D8670A8D79C5F488BD89D503A7CDA9D513B7DDB9C6A5395DC9D755E9B
DE9D6F5897E09C705A96E19D6B5592E39C523D7AE49D4A3672E59D4F3B76E79D59447FE99D6E5B8CEA9D786790EB9C827493EC9D887A95EE9D706086
F09D68597FF19D6E6080F29D66577AF39C615376F59D5C4F6EF69D5A4F69F89D413750F99D3E344FFB9D3E3450FD9C302545FE9D2C2242FF9D2D2242
009E977ACB029EA488D4039EA78CD6049E866ABB069E9072C8079E9677CE089E7558AF0A9E4E338A0B9F6B4EA60D9E9777D10E9F7557B1109E9373CD
119E8C6CC7139E8E6ECA149F9374CB169EA787DE179EAC8DE1189ECAAEF0199EC1A4EC1B9EAF8FE21D9EAB8BE11E9EBC9DEA1F9EA17FDC219E8A69C8
239E6849A7239E6849A7259E6748A6269E6D4EAC289E6244A22A9E6949A82B9E6A4BAA2C9E6C4DAC2E9E6D4DAC2F9F7252B1309E7656B5329E5D3E9D
339E5E409E359E5E3F9E369E513391379E4F318F399E4E308E3B9E583A983C9E6A4BAA3D9E8564C43F9E8362C1409F7454B3429E8D6CCC439E9D7BDA
449E9A79D5469E8D6CCC479EA582E0499EA482E04A9EA886E14C9E9170CD4D9ECCB1F24F9EC4A7EF4F9EC4A7EF519EA684E0539EBC9DEB549EBFA1EC
559EB494E7579EC1A3ED589EBC9EEB5A9EB393E65B9EA382DC5D9EAA8BDE5E9E7C5CB8609E8564C2619EB698E7639EBFA1EA649EBEA1EA659FC5A9ED
669FCBB0F0689EA483DD6A9EA281DB6B9EBEA1E96C9EC1A5EA6E9ECAAFEE6F9EBB9EE7709EA989DE729EBDA0E7739EBEA2E8759EBEA1E7779EAC8DDE
789EA98ADC799EB598E27A9EAD8FDE7C9EC8ADEB7D9EB396E17F9EBA9EE3809EB295DF829EC2A7E6839EC0A5E5859FBFA4E4869EBFA5E5879EB295DE
899EB093DC8A9EAA8DD98B9EB093DC8D9EB99FE08E9E8264B8909E7052AA919EA184D2929EB69BDD949EA386D3969EAF94D8979EB89EDC999EA98DD4
9A9EA285D19B9E9576CA9D9EB096D79E9EC0A8DE9F9EAA8FD3A19E9578C8A39E795CB0A49E7255A9A59E7154A8A69E7F61B5A89E795CB0AA9E7D60B3
AB9E785BAEAD9E8A6CBEAE9F9579C4AF9E9E83C8B19F987DC4B29E9D82C6B49E9A80C4B59E977DC2B69E9075BEB89E9F86C5B99EA087C5BB9E8B70BA
BC9E8F74BBBE9E9177BBBF9E9B83BFC09E9F87C1C19EA28BC2C39E9E87BFC59E967EBAC69E9077B7C79E694F98C99F7157A1CB9E927BB5CC9E8D75B2
CD9E8F79B2CE9E6F579CD09F8D77B0D19E8B74AED39E8B76ACD49E7961A3D69E8B76ABD79E725B9AD89E553F82DA9E5C4587DC9E745C9BDD9E735C9A
DE9F6C5595E09E745F98E19E695290E39E503B78E49E483470E59E4E3A76E79E56427DE99E766490EA9E7A6A91EB9E817293ED9E867993EE9E827590
F09E6F6083F09E6F6083F29E716480F49E57486EF59E5D516EF69E564A67F89E3E334FF99F413751FB9E403650FC9E2E2344FD9E2C2141FF9E291F3F
00A0B9A0DF01A0B197DB039FBCA4E104A0987BCC069F8D70C507A08366BC099F795BB30AA05D41980BA062469D0DA08969C30EA07254AE10A09F7ED9
11A0A282DA13A06F51AC14A0AC8EDC159FC4A9ED16A0C0A4EB189FC1A4EB1A9FBB9DE91B9FAA8ADF1DA0B394E61EA0AB8AE21FA08867C620A08060BE
229F8464C224A06D4EAC259F6445A327A07051AF28A07454B32AA06E4EAD2B9F7252B12CA06D4EAD2EA07E5EBD2FA0805FBE309F7858B7329F6041A0
339F593A9935A06C4DAC37A06243A1389F482B8939A05E3F9E3B9F5E409E3CA06546A53DA06A4BAA3EA06647A6409F7454B342A08160C0439F8766C5
45A0BB9DEB469F8A69C9479FA583E049A0AA88E34AA0B08FE64C9FBB9CEA4DA0AA89E24E9FB293E5509FC2A5EE519FC4A7EF539FAD8DE3549FD6BBF8
569FB293E657A0B191E558A0BFA2EC5A9FBEA1EC5BA0A988E15D9FCAAEF15EA0C8ABF060A08060BE61A08C6BC962A0B495E664A0C4A7ED65A0CBB0F1
679FCDB2F168A09F7DDA69A0A07EDA6AA0A483DC6CA0AF8FE26DA0B698E56FA0C6AAED709FAF90E1729FBFA2E873A0B99BE5759FB293E177A0BDA1E7
78A0C2A7E979A0BB9FE67BA0AF91DF7C9FC4A9E97EA0C5ABEA7F9FB79AE280A0B89CE3829FC2A7E7839FBDA2E485A0B598E086A0BDA2E488A0B296DE
899FB295DD8A9FAB8DD98BA0AD90DB8D9FBDA2E28FA06649A1909F7F60B8919F9273C993A0BEA4E194A0BFA6E196A0B095D9979FBDA3DF98A09B7DCE
9A9FA285D19CA08F70C69DA08D6EC59EA09678C9A0A0AE93D5A19F9577C8A29F9F83CDA4A0896ABFA59F8264B9A6A08C6EC2A8A0775AAEA9A0664A9D
ABA07B5EB1ACA08063B6AEA0A288CAAFA0AC93CFB1A0AA91CDB2A0A78ECCB3A0A68DCAB5A0A38AC8B7A0AB94CBB8A0A790C9BA9FA087C4BB9F8D71BB
BC9F8E73BBBD9F8D72BABF9F8E74B9C09F9177BAC1A0967DBDC49F967EBBC59F9077B8C69F937BB9C7A05A418BC9A07D62ABCAA09B85BACBA0937CB6
CDA0775DA4CFA08A73AFD09F8D77B0D2A08972ADD29F765EA1D59F78629FD69F8B75ABD79F78629DD8A04A3477DA9F5D4688DCA05A4385DDA06A5394
DE9F6C5595DF9F755F99E1A05D4786E3A04A3673E4A03F2C68E6A0533F7AE79F533E79E89F5C4781EAA074638EEB9F7B6B90EC9F897C96EEA06D5C85
F0A065547EF1A06D5F81F2A0746882F4A05B4D70F59F584A6CF6A0514565F89F3C314EF9A0403550FBA02E2442FC9F312646FE9F332848FFA02E2344
00A19F82D201A19E81D202A19E81D204A1A083D306A18669BE07A18D6FC608A17F61B80AA17B5DB60BA15A3E960DA16E50A90FA18162BD10A19171CC
11A19372CE13A18262BE14A1AF91E015A1B99CE717A1BDA0EA18A19F7ED91AA1A483DD1BA19C7AD81DA1B596E71EA19E7CDA1FA17959B721A17C5CBA
22A18464C224A17051AF25A1694AA826A17757B628A17858B72AA17A59B92BA16647A62CA17959B82DA17D5DBC2FA18463C330A17857B732A17858B8
33A17454B335A1694AA936A16647A638A16243A239A17050AF3BA16C4DAC3BA16C4DAC3DA16445A43EA16142A141A17959B941A17959B943A19573D4
45A18968C846A19F7EDA48A19270D049A1A987E34AA1A785E14CA19B79D94DA19E7BDB4EA1A380DF50A1A685DE51A1BE9FEC52A1BFA1ED54A1C5A8F0
56A19573D257A1BA9BEA58A1AD8CE359A1A483DD5BA1BB9CEA5CA1A280DD5EA1B89AE85FA1BC9EEA61A19371D062A1A381DD64A1B697E665A19D7CD8
67A1A17FDB68A1A685DE6AA1A180DB6AA1A180DB6CA1A381DC6DA1B99BE76FA1C5A9EC70A1CAAFEE72A1B699E473A1AE8FE075A1B79AE477A1C0A4E8
78A1D2B9F179A1B99CE47AA1AE8FDF7CA1B295E17DA1D0B7EF7FA1C3A8E880A1BEA2E682A1AA8CDB83A1AE91DD85A1B598E086A1B99EE288A1BFA4E4
89A1AD90DB8AA1AB8DDA8CA1B296DD8DA1B69ADF8FA18163B990A16649A191A1684BA393A18D6FC494A1C4ABE396A1A689D597A1AB8ED699A19B7CCE
9AA19475CA9BA19F82D09DA18B6CC39EA17C5EB3A0A19F82CEA1A1A488D0A2A1A488D0A4A1896BC0A5A18769BDA7A18C6DC1A8A1795CB0A9A1664A9D
ABA17A5DB0ACA17A5DB0AEA1A88FCEAFA1B098D1B1A1A990CDB2A1A88FCCB3A1A086C8B5A1A58CC9B7A1A890CAB8A1A68DC8B9A1997FC2BAA1AD96CB
BCA19E86C3BDA18F74BBBFA17D62ADC1A1967DBDC2A1947CBBC3A1937ABAC4A1947BBAC6A19880BBC7A1543C86C9A1775DA7CAA19179B6CCA1876FAD
CDA15B438BCEA16D549AD0A18B74B0D1A19681B4D3A16F579AD4A18F7AAFD6A18771AAD7A1654F8FD8A1473175DAA14E377ADBA1493475DDA1664F90
DEA1725B99E0A1695292E1A15C4685E2A1503B79E4A1422E6BE5A14F3A76E7A156427DE9A172608FE9A172608FEBA17F6F93ECA177678EEEA16A5984
EFA1675681F1A166577DF2A168597CF4A157486FF5A1504168F7A1483C59F8A1403650F9A13D324EFBA1241A3AFCA1251B3BFEA1281E3EFFA1281E3E
00A2A083D301A38F73C402A29C7FD004A29074C606A27F62B707A38C6EC408A2795CB20AA37E60B80BA3593E950DA26548A10EA3684AA40FA2795AB5
11A28263BE13A28B6BC514A2B597E516A2B89BE717A2AA8BDF18A2B192E41AA3AD8CE21BA29D7CD81DA3B090E41EA29170CE1FA26F50AE21A27757B5
22A28E6DCC24A36B4CAA25A2694AA827A27C5CBB28A27D5CBC29A28E6CCC2BA2694AA82CA37757B62EA38D6BCB2FA28967C730A27757B632A28160C0
33A27353B334A27252B137A26F4FAE38A2694AA939A37E5DBD3AA27252B23CA36F4FAF3EA36748A73FA26647A640A37151B142A37F5EBE43A28D6BCB
45A2906ECE46A38C6BCB47A3A585DC49A38261C14AA2A27FDF4CA29B78D94DA39C79DA4EA29371D150A3A583E051A29575D053A2B898E954A2B899E9
55A2BD9FEC57A29876D358A39775D35AA3C8ACF15BA2C3A6EE5CA3BEA0EC5EA39977D55FA2CAAEF161A3BFA2EC62A29876D564A38A69C865A29674D3
66A29B79D868A38F6ECC6AA3AD8DE16BA3B394E46DA2A07FDA6EA2B99BE66FA3C3A7EC71A3C6ABED72A2C0A4EA74A2AB8CDF75A2C3A7EA76A2C3A8EA
78A2D1B8F179A3CAB0ED7BA2A484DA7CA2B194E07EA2CEB5EE7FA2CBB1EC80A3C7ADEA82A3B194DF83A3AE90DD85A2B093DE86A3B396DF87A3B397DF
89A2B397DE8BA2A88AD88BA3A98CD98DA3B499DE8EA2BBA1E190A29577C991A3B79DDE93A26649A194A3684AA296A28263BB97A28465BD99A37053A9
9AA28E6FC69BA28C6DC49CA39070C79EA2795BB19FA27B5DB3A1A28C6EC3A3A28B6DC2A4A28668BDA5A38769BEA7A38062B7A8A36E51A5AAA3654A9C
ABA27356A8ACA2997EC7AEA2AF96D1AFA2B39CD3B0A2AB92CEB2A3A58CCBB4A29C82C6B5A2A68DCAB6A3A48CC9B8A3A891CABAA3B9A4D1BBA3AE98CC
BCA2A38BC6BDA2876BB6BFA28267B0C0A3876BB6C1A29077BAC3A2947BBBC5A29A82BDC6A29E87BEC7A3523A84C9A38F77B4CAA29078B5CCA260488F
CDA2644B92CFA38D76B1D0A39782B6D2A28C76AFD3A3664D93D5A28A74ACD6A2927EAFD7A2513A7DD9A3584185DAA2553F81DBA24F397BDDA26D5697
DEA3846FA2E0A25F4989E1A34D3877E3A33F2B68E4A3483370E5A2493571E7A365508AE8A36E5A8EEAA3796891EBA27E6F92ECA371608BEEA2746589
EFA36F5F85F1A263547CF2A367597CF4A258496FF5A34F4168F7A2433756F8A33E334FF9A23C314EFBA2211737FCA31E1434FEA2261C3CFFA2251B3A
00A48B6FC102A48F72C403A49074C604A49074C606A37257AB07A4775BB009A4684BA20AA47C5EB60CA47457AF0CA47457AF0FA47557B10FA47557B1
11A46547A213A48364C014A4C3A6EC16A4BDA0EA17A49575D019A49776D31AA3AD8CE21BA3B698E71CA4A786E01EA47F5FBD1FA47C5CBB21A38A69C8
23A47454B223A47454B225A46748A627A48261C028A37C5CBB2AA46F4FAE2BA46546A42CA47252B22DA48765C52FA47959B831A46C4CAC32A37353B3
33A47050AF34A46F4FAF36A46647A638A46848A839A47F5EBE3BA47151B13CA46748A73DA47353B33FA48463C340A48E6CCC41A48665C543A46C4CAC
44A38A69C946A4916FD047A48D6BCA49A47E5DBD4AA47555B44BA48160C04DA4AD8CE44EA4A583E050A49876D651A49674D453A4A887E054A49170CC
55A3BA9BEB57A4B99AEA58A4BA9BEA59A4BEA0EB5BA4CAAEF25DA4C0A3ED5EA49E7CDB5FA49B7AD760A4CFB4F462A4A382DB64A38A69C865A48D6CCA
66A48E6DCB68A49C7AD869A4A483DD6BA4A685DE6CA4B091E36EA4B496E56FA4C0A4EA70A4C4A8EC72A4B597E473A3B698E475A4C0A4E976A4B79AE5
78A4B698E479A4BEA2E87BA4B496E27CA4B497E27DA4AC8DDE7EA4BA9EE580A4C2A7E882A3B194DF83A4B395E084A4B99DE386A4B598E087A4B99DE2
89A4B498DF8AA4B497DF8CA4B194DD8DA4B89CE08FA3C3AAE590A4C3A9E591A4B79CDF93A4684BA394A45F429A96A465489F97A46F51A898A4684BA1
9AA46D50A79BA48667BE9CA49273C99EA49D80CDA0A48768BEA1A48465BBA2A47A5CB2A4A49173C5A5A48365BAA6A48769BEA8A46A4EA1AAA4694DA0
ABA48164B7ACA49F83CAAEA39E83C9AFA48569B8B1A4997EC6B2A49478C3B4A4AD95CEB5A4A991CCB6A4A289C8B8A4AA92CBB9A49B82C3BBA4A188C5
BCA39E86C3BEA38267B2BFA47E63AEC0A49980BFC1A3977EBDC3A49177BAC5A4957DBBC6A48D75B5C7A4513983C9A4A18CBECAA49A84BBCCA4624992
CDA48971AFCFA48E76B2D0A49782B6D1A3917BB2D3A46B5297D5A47F68A5D6A4816BA4D7A4452F73D8A4543D81DAA4513B7EDBA43E296ADDA47B659F
DEA3846FA2E0A44F3979E1A4493473E2A4473270E4A44E3A77E6A356417DE6A4614C88E8A4746291EAA3796891EBA375648EECA46F5E8AEEA46A5884
EFA46E5E85F1A465557DF2A46A5C7DF3A473687FF5A456496BF6A4524664F8A4403650F9A4453C53FBA4211737FCA41F1535FEA41E1434FFA41E1434
00A59175C701A59174C703A59276C804A59074C605A59275C807A5654A9E09A55A3F950AA560449B0CA57658B10DA66549A10EA56649A20FA57355AF
11A57556B113A5795AB614A5B99CE716A5BC9EE917A5A07FD918A59775D31AA5C4A7EE1BA5B495E61DA69170CE1EA56F50AE1FA57656B420A67252B0
22A57B5AB924A57656B525A56F50AE26A57858B728A57B5ABA29A59270D02BA56A4AA92CA56B4BAA2EA58B69CA2FA58160C030A56647A632A56C4DAC
33A57050B035A56E4EAE36A55F409F37A56B4CAB39A67B5BBB3AA67252B13CA56D4DAD3DA57656B63FA58F6DCE40A69B78D941A59977D843A66748A7
45A55D3E9D45A55D3E9D48A5B395E549A6A989E04AA58261C14CA59573D34DA69573D34EA5A380DF4FA69775D652A5A785E153A5A785E254A5B090E4
55A59F7DDB57A6AF8EE558A5BC9DEB59A5C5A7F05BA59B7AD65DA5BD9EEB5EA6C2A5EE5FA59B79D861A5C6AAEF62A5B99AE964A6B293E565A58C6BCA
67A5A07EDB68A6AD8DE269A5A887DF6BA5AC8BE16CA5B192E46EA6B293E46FA6B192E370A69D7BD772A5AC8CE074A6A888DE75A6B89AE577A6B597E3
78A5B294E279A5AB8CDE7BA5BEA1E77CA5A98ADD7DA5AD8FDF7FA5AF91DF80A5B294E082A5C2A7E883A5D1B8EF84A5BEA3E586A5AE90DD88A5C1A6E6
88A5C1A6E68AA5AE91DC8CA5AD90DB8DA5AE92DC8FA5AE92DB90A5B195DC91A5B599DE92A5AC8FD995A56C4EA696A660439A97A660439A99A561449B
9AA66B4DA49BA67B5DB49DA59374C99EA69B7DCD9FA5A487D1A1A6A98ED4A2A59E81CDA4A59679C9A5A59577C8A7A57558ACA8A57255A9AAA58164B8
ABA59072C2ADA6A990CFAEA6876ABAB0A59F84C9B1A5997EC6B2A5967AC4B4A5A78ECCB5A5A288C9B6A59A80C4B8A5A38AC8B9A6BAA5D3BBA6997FC2
BCA59A80C2BDA68669B7BEA5886DB7C0A59379BCC2A59D85C0C3A5937ABBC4A6967DBCC6A66C529CC7A5523984C9A6957EB9CAA58E76B5CCA5674E96
CDA5957EB6CEA68B73B1D0A59680B5D1A68B74B0D3A5654E90D4A67C64A4D6A5674F94D7A5483175D9A5584184DAA5473173DBA64F387BDDA579629E
DEA65F4889E0A54E3979E1A54D3877E2A54F3A78E4A5553F7DE5A66B5690E7A6746193E8A57A6895EAA5624E86EBA56D5B8AEDA56F5E89EEA574658A
EFA56F6086F0A564537EF2A566587BF4A66E6379F5A5615570F6A5514563F8A53F3550F9A6312745FBA61E1434FCA5221838FEA5221838FFA5201636
00A78E72C402A79074C603A79073C604A78B6FC106A68468BB07A76F53A709A7583E930AA654398F0BA763479E0DA76D50A90EA66E50AA10A77657B2
11A76446A112A76B4DA814A7B093E015A7C4A8ED17A7BC9EE918A69C7BD919A6AB8CE11BA7AE8EE41CA7B394E61EA67253B120A67252B020A77C5BBA
22A67353B224A76F50AE25A77555B426A67E5DBD28A67A5AB929A78E6CCC2BA76D4EAD2CA67A59B92EA6916FCF2FA78362C230A78261C132A76748A7
33A77D5CBD35A78160C036A77656B638A77252B239A76D4EAD3AA76D4DAD3CA76A4AAA3EA77A5ABA3EA77A5ABA40A79774D641A79572D343A76B4BAB
45A77757B746A75D3E9D47A78D6BCC49A6A989E04AA66D4EAD4BA78564C44DA78160C04EA78362C250A78362C251A78968C853A79F7DDC54A6B08FE6
55A6B291E757A6AF8EE559A7C2A5EF5AA6C6A8F05CA7A281DD5CA7A281DD5EA7AF8FE45FA7C6A9F061A69978D562A6C4A7EE64A7C5A8EF65A69C7AD8
66A7BA9BE968A6AD8DE26AA7A988E06BA7B191E46DA6BA9DE86DA7AB8BE16FA7AB8BE071A79473D072A7A484DC74A7BB9EE775A7BEA1E976A7BC9FE7
78A6B294E279A6B89AE57AA7BC9FE67CA7B597E37DA7C8AEEC7FA6B193E080A7B99CE482A6BFA4E783A6C7ACEA85A6B598E186A7DFC8F587A7DBC4F3
89A6B99DE28AA7CFB6ED8CA7B397DE8DA7B397DE8EA7BA9EE190A7A88AD892A7AC8FD993A6AF93DA94A7A081D395A7A386D397A7563A9198A763469D
9AA76A4DA49BA67B5DB49DA78263BA9EA78567BDA0A6A083CFA1A79172C6A3A6B197D6A3A79375C6A5A77658ADA7A7775AAEA8A76F52A6A9A6775AAE
ABA68063B6ADA79F84CAADA79F84CAAFA69E84C9B0A69E83C9B2A69F84C8B4A7967AC3B5A69B81C5B6A7A58CCAB8A7AC94CCB9A7B29CCFBAA6B5A0D0
BCA78266B4BDA79E85C3BFA79B82C1C1A7947BBDC2A79178BBC4A7957CBBC5A7846AB0C6A74F3681C7A6523A84C9A7947DB9CAA7846AAFCCA78D75B3
CDA79179B5CFA6957FB6D0A7947EB5D2A75A4289D3A7654D92D4A76A5296D6A75F488AD7A74A3378D8A7634B90DAA64E377ADBA64F387BDDA7664F90
DEA7543E7FDFA7564081E1A7584281E3A7594482E4A7644E8CE5A66B5690E7A76C578FE8A7756292E9A75E4A83EBA673618DEDA7796A8EEDA7796A8E
EFA76C5C84F0A76C5D82F2A76E617FF3A76D617CF5A7625770F6A64D4161F8A6413651F9A7211737FBA71E1434FCA61F1535FEA71E1434FFA71E1434
00A88F72C501A88A6EC103A8886CBE04A89275C806A89D80D207A87459AC09A85D42980AA8674BA10CA8785AB20DA87759B20EA8553A920FA86A4DA6
11A86D4FA913A8694BA614A88C6CC715A8BFA3EB17A8B698E618A89675D31AA99D7BD91BA8A888E11DA9906FCD1EA87051AF1FA87959B821A8694AA8
22A86A4BAA24A86849A825A87252B126A87555B428A87756B629A89A77D82BA87454B32CA8805FBF2DA89775D52FA87B5BBB30A88563C432A88766C6
34A87353B335A87151B136A85F409F38A87353B339A86546A53AA86748A73CA87959B93EA88665C53FA88564C540A88866C742A89270D143A8805FBF
44A87555B546A86243A248A88362C249A87958B84AA88C6ACB4CA8AC8BE24DA8906FCE4EA87454B450A87656B652A88261C152A88261C154A89875D6
55A8A582E057A8B191E758A89B79D75AA8BA9BEB5BA8B696E85DA8C6A9F05EA8A583DF5FA8C2A5EE61A8AB8AE262A89876D463A89170CE65A8CEB3F3
67A8CDB2F268A8C1A4EC6AA8BEA0EA6BA8AE8EE36CA8C0A3EB6EA8A786DF6FA8A887DF71A89675D272A8B597E473A8C0A3EA75A8C2A5EB77A8C4A8EB
77A8C4A8EB79A8C8ADED7BA8AC8DDF7CA8B092E17DA8D0B6F07FA8AE8FDF80A8B598E281A8BDA1E683A8BFA4E785A8D0B7EE86A8D3BBF087A8D4BCF0
89A8D6BFF18AA8CEB6EC8CA8B599DF8DA8AC8FDB8EA8B295DD90A8A98CD991A8A98CD893A8B99EE094A8AC8FD996A8AA8ED697A88566BD98A8795BB2
9AA863469D9BA85F42999DA87153AA9EA864479D9FA8674AA0A1A8795BB1A3A88264BAA4A87B5DB3A6A87558ADA6A87558ADA8A98264B9AAA87C5FB3
ABA8A58BCDACA89376C5ADA88D70BFB0A8AA91CFB0A8AA91CFB2A8A990CEB3A89F84C8B5A8AA91CDB6A88064B4B8A8AF98CEB9A8AF98CEBBA8967BC0
BCA89277BEBDA89277BDBFA9AB95CAC0A89F87C3C2A89075BAC3A99E87C1C5A8553C87C6A8533A85C7A8694F9AC8A88E75B6CAA8917AB6CCA8957FB7
CDA89680B8CEA88B73B2D0A88971AFD2A8584087D3A88771ABD5A8836CA8D6A8584185D7A8533C80D8A8654D91DAA83F2A6CDBA878629DDCA86D5697
DEA85C4587DFA8634C8DE1A85B4585E2A8543F7EE4A86C5691E6A8776395E7A86E5A90E9A85B4781EAA86B578AEBA8705E8CECA879698FEEA86A5985
EFA86A5A83F1A8786C86F2A86F627FF3A870647DF5A862586FF7A83F3550F8A8423951F9A81F1535FBA8201636FCA81F1534FEA81E1434FFA81E1434
00A9896DBF02A9987BCE03AA9B7ED004AA8F72C505A99F82D307AA866ABC09AA6E52A70AAA7053AA0CAA8769C20DA96548A00EAA63469F10AA684BA5
11A961449E13AA7F60BB14AA8465C115AABB9DE817A9B394E518AAA685DF19AA9272CF1BAAA584DF1DA9906FCD1EA97253B11FAA8564C321A97656B5
23A96445A323AA6D4EAC25AA8362C226AA7B5BBA28A97656B52AAA9270D12AAA9270D12CAA7D5CBC2DA98E6CCC2FAA9B79DA30AA8866C732AA9370D1
34A97959B934AA8B6ACA37AA7151B138AA7555B539A97B5BBB3AA97D5CBD3CA97857B73EAA8564C53FA98765C640AA8E6CCD42A99C79DA43A98968C8
44A97252B246AA7050B048AA58399849AA6243A24AAA7655B54CA98867C74DAA7F5EBE4FAA9674D450A9BA9BEA51AA906ECF53AA7454B454A98867C7
56AA906ECE57A9AC8BE458AAB393E65AA9BFA1ED5BAAC9ACF25CAAC9ACF25EA9C0A2ED60A9A886E161AAAA89E262A9AA89E264A99674D365AA9F7DDC
67AA8766C568AA8262C069A9CBAFF16BA9A281DC6CAAB293E56EAAA584DE6FAAB99BE871A99C7AD872AAAB8BE074A9BFA2EA75A9BC9FE877AACCB2F0
78AAB698E579AAB193E27BAAA888DD7CAAAA8ADE7DAAB496E27FAACDB4EF80A9B699E381A9BFA3E783AACAB0EC84AACEB5EE86AAD3BBF088A9C5ABE9
89A9C5ABE88AAAB89CE28CAA9E7FD58DAAA384D78FAAAF92DC90AAA98BD991AAAE91DB93A9B79BDF95AAB69BDE95AAB69BDE97AAAE92DA98AAB89EDE
9AA98365B99BA960439A9CA9684BA29EAA664AA09FA95E4297A1A97254AAA2A9795CB1A4AA63479CA5A962469BA7AA795BB0A8A98264B9AAA98769BB
ABAAA185CCADA9BDA7DAAEAAB69ED6AFA9AC93D0B0A9AC93D0B2AAA990CEB3A99E84C8B5AA8C70BEB7AAA086C7B8A9A38AC8B9A9997FC3BAA9A58CC8
BCA9A38AC7BDAAA992C9BFA9AB95CAC1A99076BBC2A99880BFC3AA957CBCC4A96D529EC6A9674D98C7A98267B0C9A97A60A8CAAA6A509ACCA9927AB6
CDA99079B5CFAA8A72B1D0AA7C62A9D1A97C64A7D3A98068A8D4A98068A8D6A94F387DD7A9584185D9AA50397DDAAA60498BDCAA634C8EDDAA594385
DFAA6A5394E0AA634C8DE1AA5B4585E3A96E5894E4AA67518DE6AA715D93E7AA68538CE8A9624D88E9A9655189EBA97B6B92EDA977678DEEA9695884
EFAA706086F0AA736586F2A9706380F4A9625573F5A960556EF7A9494055F8A9291F3DFAAA211737FAA91E1434FCAA1E1434FEA9211636FFA91F1534
00AB9B7ED101AB9073C603AB876CBE04AB886CBF06AB876BBE07AB856ABC08AB785DB00AAB7155AB0CAB8163BC0DAB7E60B90EAB7E5FB910AB684BA5
11AB5F429C12AB6E50AB14AB906FCC15ABAB8CE116ABAD8DE218ABB597E71AAB8464C21BAB9573D21DAB8262C01EAB6A4BA81FAB7C5CBB21AB6E4EAD
22AB7858B723AB7A5AB925AB7252B126AB7858B828AB6C4CAC29AB8B6ACA2BAB916FD02CAB9472D32EABA481E02FABAD8CE631AB9673D432AB9976D7
33AB9B78D935AB8B69CA36AB8362C238AB7858B839AB8563C43BAB8866C73CABBA9BEC3DABB695EB3FABAF8FE540AB8C6BCB41AB8C6ACB43AB8E6CCD
45AB5F409F46AB593B9A47AB6949A948AB5D3F9E4AAB593B9A4CAB6646A64DAB7353B34EAB7D5CBD50AB8867C751AB8D6BCC53AB8968C754AB6D4DAD
55AB805FBF57ABB191E758ABC1A2EE5AABB494E65BABC9ACF25CABC2A4EF5EABC2A4EE5FABCEB2F460ABC7AAF162ABAA8AE164AB9F7DDB65ABA887E1
67AB9A78D668AB9371D06AAB8C6BC96BABAB8BE16CABC1A4EC6DABC8ACEF6FABAB8BE171ABAB8AE072ABA787DE73ABAF8FE275ABDAC2F776ABC8ACEE
78ABCFB5F179ABA584DC7AABBC9FE77CABB091E17DABB799E47FABBFA3E880ABD1B8F082ABBEA2E783ABC0A4E784ABB99CE386ABBFA4E687ABBEA2E5
89ABC2A8E78AABBEA2E58CABAB8DDB8DABAF92DD8FABB498DF90ABB99DE192ABB093DC93ABAF93DB94ABB195DC96ABB499DD97ABBA9FDF99ABC4ABE4
9AABC0A7E29BABBDA4E09DABA386D29EABA183D1A0ABAD91D6A1AB9E81CEA2AB9C7FCCA4AB7D5FB5A6AB7B5EB2A7AB9376C6A8ABB096D5AAAB9476C6
ABABA387CEACABAC92D2AEABB9A2D8AFABB49CD5B1AB987CC5B2ABAC93D0B4AB8164B5B5AB977CC3B6ABA890CCB8AB977CC3B9AB9C82C5BBAB997FC2
BCABA790C9BDABA992CABFAB957BBFC0AB957CBEC2ABA58FC5C3AB8368B2C4AB5E4490C6AB7359A2C7AB9880BCC9AB795EA8CAAB765CA5CCAB967FB9
CEAB8D75B3CFAB8A72B1D0AB8167ACD2AB6B529AD3AB775EA4D4AB7960A3D6AB442E73D7AB725A9DD9AB442E71DAAB70589ADBAB755E9DDDAB574183
DEAB60498BE0AB654E8FE1AB675090E3AB786399E4AB766197E5AB756096E7AB644F8AE8AB705C90E9AB5F4B84EBAB7F6F94ECAB77678EEEAB655482
EFAB6F6086F1AB67587DF2AB5A4A75F3AB5A4B72F5AB5C5169F7AB403651F8AB302546FAAB2C2242FBAB2B2040FCAB271D3DFDAB211736FFAB1E1434
00AD886CBE01AD866BBD03AD7E63B504AD795EB005AC8267B907AC795EB009AC886BC10AAC674BA10CAD6B4EA50DAC7759B20EAD8869C310AC684BA5
11AC6346A013AC8162BE14AC8364C015ACA281DC17ACAB8BE118ADBFA1EB1AAC7B5BB91BAD8A6AC81CAC8A69C71EAC694AA81FAC694BA821AC7353B2
22AD6647A624AD6344A325AD7353B226AC7757B628AD6748A729AC8968C82BAC8866C72CAD8F6DCE2DADB393E92FADB190E831ADC0A1EF31ACB392E9
33AD9F7CDC34AD9977D836ADA583E137AC9270D139AD7E5DBE3AAD8362C23CAD8160C13EACB494EA3FADBA9AED40ADBFA0EF41ADC0A1F043ADBE9FEE
44ADC1A3EE46AD7454B447AC5E3F9E49AC5A3B9B4AAC5E3F9F4CAC6647A64DAC6E4EAE4EAD6B4BAB50AC7555B551AC8564C452AD9875D654AD8664C5
55AC906ECF57ACAF8EE658ACB291E75AACB393E85BADA684E05DACC1A3EE5EACBB9CEB5FACB99AEA61ACB798E962ACB899E964AC8969C565AC906FCD
66ADA989E068ADA989E16AAC906ECD6BAC8C6BCA6CAD9977D66EACB292E46FACCCB1F170ACAE8FE272AC9E7CD973ACB091E375ACAC8CE076ACBEA1E9
77ADC2A6EB79ACBEA2E97BADA888DD7CACB092E17EACB79AE47EADBDA0E780ACBFA3E882ACB699E383ACAD8FDE84ADAC8EDE86ACB395E087ACB699E2
89ACAA8CDB8BACA384D78BACA384D78DACAC8EDB8EACB195DE90ACAE90DB91ACB498DE93ADC0A7E494ADBAA0E196ACB296DC97ACBCA2E198ACC8AFE6
9AACC1A8E29BACC0A7E19CADAD91D89EACA589D3A0ACAD92D7A1ACA78BD3A2ADA184D0A4ACB196D7A5ACB298D7A6ACB298D7A8ACA58AD0A9AD9D80CC
ABACA78DD0ACACA58BCEAEACAB91D1AFACA68CCEB1AD9073C2B2AC977BC5B4AC8568B8B5AD9D83C7B6AD967BC2B8AC9579C2B9AD8C70BCBBACA58DC9
BCACA890CABEAC9277BEBFAD8F74BCC0AC9379BDC2AD684E9BC3AD614793C4AC7459A6C6AD9179B9C7AD6D539FC9AC7358A3CAAD8E75B6CCAC9F8ABD
CEAC947DB6CEAC947DB6D0AC7C62A9D2AD7A60A6D3AD6D549BD5AC624990D6AD553E83D8AD50397ED8AD50397EDAAD61498DDBAD523B7EDCAD4E387A
DEAC594284E0AC735C99E1AC675090E3AC776399E4AC7A6699E6AC7B6898E7AC66518CE8AC66518BEAAC847497EBAD7D6D93EDAC705F89EEAC6B5A85
EFAD655481F1AC66577DF2AC5D4D76F3AC56466FF5AC584E66F7AC322747F8AC302545F9AC322747FBAD312646FCAC2F2444FDAC2C2141FFAD2E2343
00AE8065B701AE7A5FB103AE775CAE05AE7157A906AE6F55A707AE7056A809AE7C60B30AAE8D70C60CAE6D50A80DAE785BB30EAE6C4FA710AE7052AC
11AE7658B212AE7859B414AE9A7AD415AE9675D017AEC5A9EE18AEBEA0EB1AAE7051AE1BAE7757B51CAE6D4EAB1EAE6749A61FAE6849A721AE7D5DBC
22AE7252B124AE5D3F9D25AE6E4EAD27AE7454B327AE7454B32AAD7D5CBC2BAE7454B42CAD8F6DCE2EADB393E92FAEC3A4F131AEC5A7F232AEB797EB
33AEA583E235AEA07DDE36AE9674D437ADA07EDD39AEAD8CE53AAEA280DF3BAEAB89E43DAE8866C73FAEC0A1F040AEBD9DEE42AE9E7BDC43AE9A77D9
45AEB696EA46AE8D6BCA47AE7C5BBC48AE7A59BA4AAE6243A34CAE6B4BAB4DAE6F4FAF4FAE6A4AAA50AE6A4AAA51AE7353B353AEAA88E454AEA180DC
55AE8A68C956AE906ECF58ADAC8BE559AEBD9FED5BADA684E05CAEB494E75EAEB595E960ADA988E261AEAE8EE462AEAB8AE364AEB899E966AEB191E6
66AEB191E668AEA583DE6AAEB697E76BAEB696E76CAEB394E66EAE906ECD6FAE7F5FBD71AEA685DD72AECDB2F274AE9573D174AE9573D176ADB394E3
78ADBB9DE779AEC0A3EA7BAEB192E27CADBCA0E77EAEB99CE57FAEB99CE580AEBEA1E782ADC1A6E983ADB294E185AEBDA1E685AEBDA1E687ADBA9EE4
89AEB699E18BADA687D98BAEA384D88DAEB79BE18FAEB79BE090AEB99DE192AEB79CE092AEB79CE094ADBAA0E196AEA88AD797AEAB8FD999AEA98DD7
9AAEB297DB9BAEAC8FD89DAEA487D39FAEB398DA9FAEB398DAA1AEAA8FD5A3AEAF94D7A4AEA78CD2A5AE987BC9A6AD8C6FBFA8AE9577C8AAAE9F83CD
ABAEAE94D4ACADB49BD6AEAE9D81CAAFAEAA91D0B1AE8E70C1B2AE9478C4B3AE9A7FC7B5AD9D83C7B6AE8467B7B8AE8366B5BAAEA78ECABAAEA78ECA
BCAE997FC2BEAE9E85C4BFAE9379BEC1AE6C519FC1AE6C519FC3AE5E4491C5AE9178BAC6AE684E99C8AE8065ADC9AE7157A1CAAD8E75B6CCAD947CB8
CDAE8A71B2CFAE8E76B3D0AE866DAFD1AD7A60A6D3AE624A91D4AE6B5299D6AE50397ED7AE8872A9D8AE5C4489DAAD61498DDBAE4C3679DDAE533D7F
DEAE553F81E0AD6F5897E1AE7C679DE2AD78629AE4AE756097E5AD735E95E7AE66518CE8AE776593EAAE817196EBAD7D6D93EDAE6B5A87EEAE6B5B85
F0AE6B5C81F1AE62537AF3AE6A5F78F4AE645970F5AE473C59F6AE392E4DF8AE291E3EF9AE2A1F3FFBAE2D2243FCAE2E2343FDAD322747FFAD2E2343
00AF775CAE02B07156A803AF7056A805AF7359AB05B07B60B307AF7A5FB108AF7E63B50AAF8568BD0BAF8668BF0CAF8063BA0EAF684BA410AF694CA5
11AF785AB413AFA585DB14AFAD8EE115AFBA9DE817AFC2A5ED18AFC4A8EE1AAF7253B01BAF7051AF1CAF6D4EAB1EAF6D4EAC1FB07858B621AF7F5EBD
22AF7253B124AF6E4FAE25B07A5AB927AF694AA928B08463C329AF7E5EBE2BAF7858B82CAF9674D42DAFAB89E52FAFCCAFF631AFBD9EEE32AFB493EA
34B08766C735AF8E6CCD36AF9371D238AF8563C439AF8D6BCC3AB09774D63CB08867C83DB0A683E23FAFA07EDC40B09271CF41AFC4A5F243B0916FD0
45B0AF8DE746B09D7ADA47AF9C79D949AF7E5DBD4AAF7151B14BAF6B4BAB4DB06647A64FAF6444A450B05F409F51AF6D4EAD52B06C4CAC54AFB393E9
55AFAA89E357AF9572D358AF9270CF5AAFC1A2EF5BAFCCAFF45CAFD5B9F85EAF9876D560AFA17FDD61B07454B363B0B393E664AF9F7EDB65AFB191E5
66B0A281DC68B0AD8CE369AFC1A3ED6BAFB394E66DAFB292E56DAFB292E56FAF8C6BC971AF8D6CCA72AFA685DD73AFCCB1F175AF9979D477AFA482DC
78AFA787DD79AFA585DD7AAFAA8ADF7CAFA888DD7EB0BA9DE67FB0B699E480AFC5A9EB81AFBA9DE583B0B597E284AFAE8FDF86AFC7ADEB88B0CCB2ED
89AFBA9EE48AAFAF91DE8CB0B194DE8DB0AE91DD8EAFB295DE90B0B093DD91AFA88AD993AF9D7DD394AFA486D695B0AD90DA97AFA88BD799B0A486D5
9AB0A88BD69BAFB297DB9DAFA587D49EB0AC90D7A0AF9E80CFA1AF8C6EC1A3AFAB90D5A4B0BAA1DCA5AFA386D0A7AFAF94D5A8AFA78CD1A9AFA084CE
ABB0B097D5ACAF8E71C0AEAFAE95D2AFAF9A7EC8B1B0A388CCB2AF9579C5B3AFA58BCCB5AF8D6FBFB6B08064B3B7AF8568B7B9AFA991CCBAB0A289C8
BCB09F86C6BDB09D83C4BFAF8568B6C0B0604593C2B0634997C3AF7156A2C5AF7359A4C6AF6F54A1C7AF7D62ACC9AF866CB2CAAF8C73B5CCAF927AB7
CDAF9179B6CFAF947DB6D0AF9B86B9D1AF846CADD3AF644B93D4AF563E85D6AF3D276CD7AF71599BD9AF4E377BDAB04C3579DBAF523C7FDDB04C3678
DEAF564082E0AF634D8DE1B0745E98E2AF7F6B9EE4AF7A6699E5AF766297E7AF5F4A85E8AF786594EAAF817196EBB0786790EDAF685786EEAF6C5B85
EFAF645380F1B0605079F2AF5E4F75F3AF675B76F5B03E3351F6AF352A4AF8AF2F2444F9B0362A4BFAAF291E3EFCB0291F3FFDAF2D2242FFAF2E2344
00B07156A802B17A5FB103B17E63B504B17E63B606B17E63B607B07E62B509B19174C70AB1977ACD0CB08B6DC50DB08062BA0FB08B6CC610B06448A0
11B07E5FBA12B1A788DB14B0BDA0EA16B0C4A8EE17B1C4A8EE18B0C4A8EE19B1BC9EEA1BB17253B01DB16C4DAB1EB07050AE1FB17555B320B18867C6
22B18362C123B17656B525B07A5AB926B06244A228B18B69C92AB06D4DAD2BB08362C22CB19775D62DB0AC8AE52FB1C7A9F330B1BC9DEE32B19977D8
34B18F6DCE35B19977D836B1A785E338B1A885E439B19976D73BB1916FD03BB1916FD03DB1A482E13FB19B78D940B1A886E341B1B797E943B0916FD0
44B1906DCF46B1AC8AE547B1B392E949B1A785E24AB18F6DCD4CB17252B24DB16B4BAB4EB18160C050B05F409F52B06C4CAC52B15E3F9F54B0B190E7
56B0A381DF56B1BB9CED58B18362C25AB0B798EA5BB1B494E95CB0D1B5F75EB0AF8FE45FB08665C461B1BA9BEA62B1BD9EEC63B0B393E665B1C8ABF1
67B19371D068B1A685E06AB1AC8CE36BB1B798E86DB19674D36DB09E7CDA6FB0A786E071B1AA89E072B1A584DD73B19C7BD775B1A584DD76B0A483DC
77B1C0A3EA79B0B091E27AB19271CD7CB1A98ADD7DB0B597E47FB0B699E481B1BB9EE682B1C3A8EA83B1C2A6E985B0B294E186B0C7ADEB87B0BEA3E6
88B1B395E08AB0BFA4E68CB0B194DE8DB1C0A5E68EB0A688D990B1AC8FDB91B0BDA2E392B1A485D794B0A88BD896B1A284D597B0AE92DA98B1B599DD
9AB1C1A7E39BB0AE92D99DB0B398DB9EB1B89EDDA0B1B69CDCA1B0B9A0DDA3B1C5AEE2A4B1B59BDAA5B0B197D8A7B1B59CD9A8B1B8A0DAAAB1B9A0DA
ABB19F83CCACB09D82CAAEB19C80CAAFB0977BC7B1B1B79FD6B2B1B29AD4B4B19F84C9B5B18266B5B7B1A188C9B8B0A58CCAB9B1A48BCABBB1A78ECA
BCB1A289C7BEB16D52A1BFB1604694C1B16A4F9DC1B16A4F9DC3B1A58EC5C5B1785DAAC6B07A5FACC8B19A82BDC9B1927AB9CAB19982BCCCB19982BA
CDB19983BACFB18C74B3D0B08D76B2D2B1573F86D3B1594188D4B14F377ED6B0493277D7B17860A1D9B1523B80DAB14D367ADBB0523C7FDDB04C3678
DEB04D3778E0B060498AE1B0745E98E2B08572A1E4B17E6A9BE5B1756196E6B166508BE9B1847499EAB1796792EBB0786790EDB16C5B87EEB06D5D86
EFB06B5B83F1B165567BF2B1645777F4B04C4061F5B1342948F6B1342849F8B1352A4AF9B0362A4BFBB1352A4AFCB1362A4BFDB0291E3EFFB02B2141
00B27C60B301B28064B703B27C61B304B27F64B606B2896DC007B29578CB08B2A083D50AB29E81D40BB27A5EB30DB29879D10FB27356AF10B28768C2
11B28869C312B28567C014B2BFA3EA16B2BA9DE917B2C2A6ED18B2B99AE81AB2B89AE81BB27959B71DB27152B01DB27152B01FB26C4DAB21B29876D6
22B27E5EBD24B27656B525B27050AF27B27353B228B2916FD02AB27C5CBC2BB28766C62CB29472D32EB2AB89E52FB2BE9FEF31B2A785E432B39472D3
33B28A69CA35B2A07EDE36B2B392E937B2BA9AED39B2B08EE83BB29A78D83CB2AC8AE63DB2A987E43FB2A07EDD40B29F7CDD41B2A17EDE43B2A27FDF
44B29774D646B2C0A2EF47B2C1A2F049B2AC8AE64AB2B493EA4CB2A07DDD4DB2AD8CE44EB2AB8AE550B27252B252B26A4AAA53B26949A954B27958B8
55B29573D357B2A986E359B28E6DCD59B28E6DCD5BB29F7CDC5DB2BA9BEB5EB2D8BDFA5FB2E1C8FF61B2D4B9F863B2C7AAF164B2C8ABF265B2C8ABF1
67B3C1A3EE68B3AD8CE369B2B495E56BB2C2A5EE6CB2C3A5EE6EB2AC8CE16FB29473CF71B2B89AE872B2B091E473B2BC9EE974B2B697E676B29573D0
78B2C0A4EA79B29F7ED97AB29D7CD87CB28363BF7DB29372CF7EB29877D080B2B99CE581B2BDA1E783B2C3A8EA84B2C5AAEB86B2BDA1E688B2B598E2
89B2C1A5E78AB2B294DF8BB2AB8DDC8DB2C1A6E68EB2BEA2E490B2BDA2E392B2A688D893B2A98BD994B2A687D796B2B99EE097B2BDA2E298B2CCB5E9
9AB2C4ABE49BB2B89DDE9DB2BAA0DF9EB2AD91D89FB2AC90D7A1B2BCA2DEA2B2B69CDBA4B2B89FDBA5B2B399D9A7B2AE94D5A8B2AD92D4AAB29E81CB
ABB28C6EC1ACB29577C7ADB2997CC9AFB2B69ED6B1B2AD94D1B2B2977AC6B4B29174C1B5B29D83C7B6B29F84C8B8B29E84C7B9B2A991CCBBB2AA93CC
BCB2997EC3BEB2674C9BBFB2694E9DC1B27D61B0C2B29379BDC3B2967DBDC5B2866AB5C6B27359A3C8B2937BBAC9B2937AB9CAB29178B8CCB2A18CBF
CDB2AA95C2CFB28F78B4D0B28870AFD2B2563E86D3B25C448BD5B2523B81D6B2685094D8B2735A9FD8B2735A9FDAB24C367ADCB25B4487DDB2574183
DEB2402B6CE0B2503A7BE1B2836FA1E2B28370A0E4B37A6799E5B26E5992E6B256427DE9B286769AEAB2796892EBB273618EEDB26E5D88EEB2645281
F0B265557DF1B25F4F77F3B2504266F3B2504266F5B2382D4DF6B2322748F8B2332848FAB235294AFAB235294AFCB2332848FEB2362A4BFFB2332748
00B48165B802B49276C903B38165B804B4A386D706B3A286D707B3A184D708B3A285D60AB3977ACE0BB3997CD00DB37C5FB60EB48366BC0FB38E6FC8
11B4795BB413B4B093DF14B4B394E415B4B091E317B3BD9FEA18B3C4A7EE1AB4B191E51BB39472D01DB36F50AE1EB36B4CA91FB46B4CAA21B48363C2
22B36B4BAA24B46D4DAC25B37959B827B3805FBF28B47B5BBB2AB37F5EBE2AB48564C42CB4A07DDD2DB38D6BCC2FB4B08FE831B48A68C932B48967C8
33B48261C235B3B392E936B3B493EA38B4B392EA39B3C9ACF53AB4B493EB3CB4A987E53DB49A77D93FB3CEB1F740B4CAACF541B3C5A6F243B4AD8AE7
44B3AD8CE646B48967C847B4906ECE48B4BE9FEE4AB4BA9AED4BB4BC9DEE4DB4B796EB4EB3906ECF50B39372D052B47353B353B46D4DAD54B37151B1
56B38564C457B48564C559B4C6A8F25AB3906ECF5BB47958B85CB3AB8AE45EB3BFA1EE5FB3CFB2F561B3D8BEFA62B3D0B4F663B4C6A8F165B3BD9EEC
66B4BEA0EC68B3AD8CE36AB4BB9DEB6BB49776D26CB3B899E96EB3B99BE96FB3BA9CE971B3A483DD72B4AF8FE374B3C3A7ED75B3BC9FE977B49B7AD7
78B49674D279B3AD8DE07BB49C7CD47CB3A281DA7EB49170CD7FB4A98ADE80B4AD8EE082B3C3A7EA83B3C1A6E985B3C5AAEA86B3B294E187B3B597E2
89B4B497E18AB4BA9DE48CB4C2A7E78DB3B294DF8EB3AC8EDC90B3A788D991B4AB8EDB93B3B79BE094B3B194DD96B4AC8FDA97B3C8AFE798B3C7AEE6
9AB49F80D29CB4A486D49DB4B196DA9EB3B89EDE9FB4B59ADBA1B3BBA1DEA3B4A285D1A4B49D80CEA5B3AA8FD4A7B49B7ECCA8B39678C9AAB38D6FC3
ABB39A7DCAADB4997CC8AEB4AE95D3AFB4B097D4B0B3AF96D3B2B4A48ACDB4B4A58BCCB5B49D82C8B6B3A085C9B7B3967AC4B9B3A288C8BBB3A086C7
BCB38A6EBABDB36C50A0BEB45B4190C1B37E63AFC2B3AA93C8C3B37257A3C4B37056A1C6B4967EBDC7B49E86C0C8B4AB95C6CBB49E88BECCB3A48FC0
CDB47F64ADCFB39781B8D0B372599FD2B3563E85D3B4513980D5B35B438AD5B35B438AD7B48068A6D9B35F488CDAB44B3578DBB3543D80DDB3452F71
DEB3402C6CE0B34C3677E1B45B4585E2B38875A2E4B4695390E5B35E4886E7B47C6997E8B37B6996E9B388799BEBB376658FECB3695787EEB3645281
EFB36A5A82F1B4574772F2B35B4D71F4B4312646F5B4322748F6B4312647F8B4362A4BF9B4392D4EFAB3312646FCB3382C4CFEB3322748FFB4352A4A
00B5987BCF02B5A386D703B5A183D604B5997CD006B59A7CD007B59478CB09B5876BBF0AB58165B80CB5896DC10DB59779CE0EB59D7FD40FB59676CF
11B57A5CB512B58869C214B5B496E515B5AE8FE217B5BD9FEA19B5C0A2EC19B5C0A2EC1BB5AB8BE21DB58565C31EB57959B720B57D5DBC21B57A5AB9
23B56D4EAD23B56D4EAD25B56748A626B56848A728B5916FD029B5805FBF2BB58463C32CB59270D12EB59876D72FB5B392E930B5A17EDE32B58261C2
33B58261C235B5B493EA36B5B898EC37B5B999ED39B5A17EE03AB5A785E43CB5906ECF3DB5926FD13EB5A07DDE40B5CCAFF642B5BB9BED43B5AD8BE6
44B5C1A2F146B5BE9FED47B58F6ECB48B59776D44AB5C2A3F04CB5C1A3F14DB5B594EA4EB5C3A4F150B5A381DF51B5AC8BE553B56C4CAC54B5593A9A
55B550329157B56C4DAD58B58F6ECC5AB5C5A8F15BB58A68C95DB59270D15EB59C7AD960B5BE9FED60B5BE9FED62B5DDC3FC64B5D3B8F766B5BA9BEA
66B5BA9BEA68B5BA9BEA69B5CEB2F46BB5C5A8EF6DB5906FCC6EB58C6BC96FB5B293E471B5B697E772B5B394E573B5A989E075B5A483DD76B5A686DE
78B5AE8EE179B59573D17AB59F7ED87CB59F7ED77DB5A584DC7FB5AA8BDE80B59776D181B59A79D583B5A989DD85B5A889DC86B5AE8FDF88B5AF90DF
89B5C2A7E88AB5C4AAE98CB5BFA4E68DB5BA9EE38EB5BDA1E490B5B99EE291B5AA8CDA93B5AD8FDB94B5AD90DB96B5A689D797B5BCA2E298B5AA8DD8
9AB5A78AD69CB5BBA1E09DB5B89EDE9EB5B69CDD9FB5B297DAA1B5A082D1A2B58F6FC7A4B59172C8A5B5987ACCA7B5A68AD2A8B59E81CEAAB5B096D6
ABB5A589D0ADB5A287CEADB5A287CEAFB59679C7B1B5AC92D1B2B5896DBBB3B5A78DCEB4B5A086CAB6B5A085C9B8B5AE96CFB9B59F85C7BBB5654A9A
BCB55E4393BEB55C4190BFB56B519DC0B59A81C1C2B58064B2C3B57B5FAEC5B5957CBDC6B5937ABCC8B5AB96C6C9B4A28BC1CAB5A08AC0CCB57D62AC
CDB5917AB6CEB58D75B3D0B55F478FD1B55F468FD3B5533C82D5B5846DAAD5B5846DAAD7B5765DA2D9B5513B7FDAB550397DDBB5634C8FDDB4422D6E
DEB5412C6DDFB5402B6BE1B55B4684E2B5826EA0E4B5725C95E6B584729CE7B57F6D99E8B5806F98EAB57C6B93EBB574638EEDB5614F81EEB5675682
EFB5746686F1B55F5075F3B53F3353F3B53F3353F5B52F2444F6B52F2444F8B4362A4BF9B5332748FBB5372B4CFCB5382C4DFDB5332748FFB5322747
00B6A184D601B6A285D603B79477CB05B69377CA06B68C70C307B77E63B609B77C61B40AB67E63B60CB67E62B50DB68C6FC40EB6A88ADC10B6896AC3
11B68263BD13B69879D014B7A283DA15B6B698E617B6B597E719B7C1A4ED19B6B99BE91BB6AE8EE41CB69978D61EB67657B51FB67959B721B67B5BBA
23B65F419F23B76445A425B66D4DAC26B77252B128B79472D329B68B69CA2BB78968C82CB78967C82EB69E7BDB2FB6C2A3F131B78766C732B67E5DBE
33B68E6CCD34B69270D136B7A784E437B6AA88E539B78E6CCD3BB79A77D93CB78564C53DB78563C53FB78260C140B69674D642B6BD9DEF43B6BE9EEF
44B7CCAFF646B6D7BCFC47B6D2B5F948B7C6A8F34AB7CEB1F74CB6C9ABF54DB6BA99ED4FB6CBAEF650B7CFB3F852B6AF8EE753B7A280DF54B78362C2
56B66142A257B66849A958B67958B85AB7B392E95CB77353B35DB77555B55EB76D4DAD5FB67F5EBE61B7906ECF63B6B595E964B78665C465B6AE8DE5
66B69977D668B6B798E96AB79F7DDA6BB7BEA0EC6CB6C5A7EF6EB7C4A7EF6FB69574D171B6B798E772B6AC8CE273B7B091E474B7AF8FE377B7A887DE
78B6BB9EE879B7B697E67AB7A685DD7CB7A281DB7DB7C6AAED7FB6A483DC81B6B092E082B68F6FCA83B68E6DC984B68F6FCA86B69F7FD788B7A686DA
89B6B598E28AB6B89BE38CB7B396E08DB7B69AE28EB7B498E090B6AD8FDC91B7B295DE93B6AB8DDA95B7B295DD96B6BA9FE197B6BDA3E299B6B094DB
9AB68C6DC49CB69778CC9DB79576CC9EB6A386D39FB69C7DCFA1B69475CBA2B79F81D0A4B6A285D1A5B69F82CFA7B6A78CD3A8B6AC91D4AAB6BAA2DB
ABB7B39AD7ACB6B197D5AEB79F83CCAFB79F83CBB0B7A287CCB2B6A88ECFB4B69275C3B5B69377C3B6B69D82C8B7B79D82C7B9B77155A6BBB6634898
BCB7664A9ABDB6654A99BFB79075BDC0B6886DB7C2B6785CABC3B7977EBFC5B68B70B8C6B69980BEC8B6B39FCAC9B6A994C5CBB78065AFCCB68A71B4
CDB6876DB1CFB75D448ED0B77157A0D1B6614891D3B67A61A6D4B67C63A7D6B68770ACD7B66F579CD9B7523B7FDAB7685094DBB65E478ADDB7574183
DEB6453071E0B64D3778E1B667518EE3B6715B96E4B6776298E6B6806E9BE7B67C6A97E8B67D6B96EAB77A6A92EBB66D5B8AECB6604D82EEB7746688
F0B65E4E77F1B6615475F2B64E4164F4B6332848F5B6312647F6B62F2445F8B62E2344F9B6342849FBB6322747FCB6332848FEB6392D4EFFB6352A4B
00B89377CA01B89174C803B88266B904B78C6FC306B87E62B507B87C61B409B87A5FB20AB77B60B30CB7795EB10DB8866ABD0EB88A6CC20FB7B194E0
11B89677D013B8785AB314B88C6EC516B8BDA0EA17B8C1A4EC18B8BC9FEA1AB8C1A4ED1BB8B89AE91DB89A78D71EB88767C51FB86C4DAB20B86C4DAB
22B88261C024B76244A225B86445A427B86D4EAD28B87757B72AB8906ECF2AB78A69C92DB89573D42DB89573D42FB8BFA0F030B89270D132B88362C3
33B77958B934B79674D536B8A17EE038B89876D739B89875D73BB8A07DDE3CB88E6CCD3DB88967C93FB8805FC040B8805FC041B87F5EBF43B88160C1
44B8916FCE46B8C4A5F247B7C8A9F448B8C0A1F14AB7CEB1F74CB8CBADF54DB8BF9FF04EB8C2A3F150B8CDB0F651B8CDAFF652B7B08FE854B8A885E2
55B76748A857B87150B158B86041A059B88161C05BB8A381DF5CB87F5EBE5EB88261C260B88C6ACA61B8A17EDD62B89D7ADB64B88A69C965B89573D3
66B88E6CCC68B79674D469B87E5DBD6BB89674D26CB7C9ADF16EB8C6A9F06FB8C0A3ED71B89E7CD972B88A69C873B89472D075B8B292E476B7AF8FE2
78B89C7BD779B8AB8BDF7BB89D7CD67CB89472CF7DB89372D07EB8BC9EE780B79F7ED882B89D7CD683B89D7CD784B88D6CC986B89070CA87B8A485D9
88B8A586D98AB89D7DD58CB7B396E08DB89B7BD38FB7B699E190B8A182D691B8A98BDA93B8BA9EE294B8BBA0E295B8AA8CD997B89C7DD299B8A384D5
9AB89D7FD29BB8997ACF9DB89273CB9EB89474CC9FB89676CDA1B8AA8DD6A3B8A68AD3A3B8A68AD3A5B8AC90D6A6B8B89FDBA8B7AB90D4A9B8B9A1DB
ABB8B197D6ACB7B096D5AEB89D81CBAFB89F83CCB1B8A389CCB2B8A288CCB4B8AB92D0B4B8AB92D0B6B8A990CEB8B78063B4B9B8563B8CBBB75C4191
BCB8997FC1BEB88569B6BFB86C51A0C0B87E62B0C2B89E86C3C3B89B82C1C4B8947BBDC6B8957BBCC8B89981BDC9B8856BB1CAB87C61ACCCB87C61AA
CDB7765BA6CEB84F3780D0B86E549DD2B8846BADD3B78C74B0D4B8866EADD6B86E569AD7B7634B91D9B8654D91DAB86B5397DCB74F397BDCB84C3678
DFB84A3576DFB84A3576E1B88A77A4E3B8735D97E4B86B5690E6B87C6998E7B887769CE9B87E6E95EAB8786791EBB872618CECB76B5987EEB86B5B82
F0B8645678F0B8645678F2B8403454F3B73D3251F5B7382C4DF6B83E3352F8B8342849F9B72F2444FAB8302545FCB7342949FDB8312546FFB8312647
00B9886CBF01B98266B903B97D61B404B97E62B506BA7A5FB207B97A5FB209B97D61B40AB98165B90BBA876BBF0CB9876ABE0EB98A6DC310B97659B0
11B99676D013B97B5DB714B97B5DB715B9B598E316B9C3A7ED18B9BFA2EC1AB9BA9CE91BB9B596E71CB9B99BEA1EB98F6ECC1FB98060BF21B97758B6
23B98060BF24B9694AA825B97151B026B96A4BAA28BA6B4CAB2AB99371D12AB99371D12CB97E5EBE2DB98361C22FBAAD8BE730B9A280DF32B98F6DCE
33B97555B635B99D7ADC36B99D7ADB37B99F7CDD39B9A07DDF3BB99E7BDC3BB99E7BDC3EB99F7CDD3EB99F7CDD40B98361C341B98E6CCD43BA7E5DBE
44B98665C646B98E6CCC47BA9471D349B9BB9BEE4AB9B999ED4CB9D5B8FA4DBAD2B5F94EB9C1A2F150B9CCAFF651BACEB1F753B9BB9BED54B9A683E3
55B9AC8BE557B96E4EAE58B95D3F9E59BA6445A45BB9AE8DE65DB99371D25EB98D6BCB60B98160C161BA906ECF62B99573D464B98D6CCC65B98362C2
67B98766C668B97757B669B95033916BB98463C26CB98564C46DB9B091E36FB9BA9BEA70B9C7ABF072B9A786E073BA9977D675BABEA0EB76B9B090E3
77B9B495E579B9B597E67AB9A483DC7CB99675D27DB98E6DCA7FBA9776D380B9C5A9EC82B99D7DD483B99271CE84B98F6ECB86BAAA8CDB88BAA080D7
88B98C6BC88AB99B7BD38BB98666C18DBA9171CC8FB99777D090B99877D192B9AC8EDB92B9AC8EDB95B9A081D596B99F80D497B9A789D898B9A587D6
9AB9A385D59BB9A88BD79CBAA78AD69EB99878CEA0B9AB8ED7A1B9AE92D8A3B9B399DAA4B9A88CD4A6B9A98DD4A7B9AF95D7A8B9A589D1AABAB89FDA
ABB9B399D7ACB9B59CD8AEB9A084CDAFB99E83CCB1BAA78DCFB2B9A78DCEB3B9A88FCFB5B9A98FCEB6B99579C3B7B965499BB9B96A4E9FBBBA977CC3
BCB99277BFBDB97C60AFBFB9765BA9C1B98E73BBC2B9AE98CBC3BAA189C4C4B9957BBDC6B9987FBEC8B9937ABAC9B96C529ECAB99077B7CBB9947CB9
CDB9614892CEBA614891D0B9624992D1B96F559DD3BA846CADD5B98D77AED5B98D77AED7B94E377CD9B96F579CDAB9695095DBBA4D3779DDB94C3678
DEB9463172E0B97B669DE1B98470A1E3B96A5492E4BA7E6A9BE6B97F6D9AE7BA8C7C9FE8B986769BEAB9766590EBB973628CECB974648BEEB96C5C82
EFB963547BF1B94B3E60F2B9493F58F4B93F3353F5B93E3352F6B93A2F4FF7B93D3151F9B9382D4DFBB9332748FCB9302546FEB92E2344FFBA2F2444
00BB7D62B402BB7B5FB203BB7A5FB204BB7A5FB205BA7A5FB207BB8468BB09BB876BBF0ABB866ABD0BBB876BBE0DBB8569BD0EBA866ABD10BB7E61B8
11BB7154AB12BB7659AF14BA8667C115BA7F61BA17BAC1A5EC18BBC8ADF01ABAC0A2EC1BBABEA1EC1DBAC1A3EE1EBBA888E01FBB8262C020BB906FCE
22BB7151B024BB7D5DBC25BA7C5BBB27BB7858B728BB6D4EAD2ABBA17EDE2BBA9674D52CBA8967C82EBB805FC02FBB9976D831BA9D7ADB32BA916FD0
34BB906ECE35BA8C6ACC36BBD1B4F938BBD6BAFC39BBC3A4F23ABBB594EA3CBBBA9AEC3DBBAF8FE53EBBB797EA40BB9572D442BA8765C743BB9A78D7
45BB7E5DBE46BA7251B248BBA07DDC49BBBE9EEF4ABBC6A8F34CBAC6A7F34DBAD2B5F94EBADEC4FF4FBBD3B6F951BBC7A9F353BBC9ACF554BBB796EB
55BBA380E157BA6546A558BA5A3C9B5ABA7958B85BBB7757B75CBBA382DD5EBBC1A2EF5FBB9B78D861BB9270D162BA906ECE64BB9775D665BA9170CF
67BBB797E968BBB99AEA69BA8160C06BBA6B4CAA6CBB7F5EBD6EBB7958B76FBA9C7AD870BB9776D372BBBFA1EC74BB9775D375BBA17FDC77BB9271CF
78BBB394E479BBB899E77BBA9675D37CBB9876D47EBB9877D37FBBA382DB80BAA787DD81BAC0A3E983BBA787DD85BBB193E186BBC3A7EA87BA9B7BD2
89BBC9AFEC8ABA9B7AD48CBA8D6DC88DBA9171CC8FBBA182D68FBBA182D692BBA081D593BBA182D694BAA88AD996BBAB8DDA97BBA789D898BAA689D7
9ABBC7AFE79BBBC2A9E49CBBBBA1E09EBA9878CEA0BBBBA1DFA1BBB398DBA3BBA588D3A4BBA285D1A6BBB197D8A7BBB399D9A8BBBEA5DEAABBBEA6DD
ABBAB299D7ADBB9274C6AEBAA186CDAFBB9578C7B0BA8366B7B2BBAF96D3B4BBB199D3B5BB8B6EBDB6BB684C9EB7BB593F90BABBAA92CDBBBB9A7FC5
BCBBA28AC6BDBA6E52A1BFBA795DACC0BBAC96CBC2BBA48DC6C3BBA28BC5C5BAA088C2C6BB9D85C1C7BB9981BEC9BB7257A3CBBB8E75B7CCBB775CA7
CDBA7156A1CEBB604790D0BA5D458ED2BB8168ACD3BA846CADD4BB755CA1D5BB654C93D7BB71589ED9BB6B5398DABB5A4386DBBB523B7FDDBB432E6F
DEBB553F81E0BA68518FE1BA836FA1E2BB634D8CE4BB86749FE5BA796698E7BB85749BE8BA806F97EABB76658FEBBA71608BECBB705F88EEBB5F4E7A
EFBB4F3F6BF1BB4A4059F2BB4A4058F3BB4C4259F5BA423754F6BB493F58F8BA3A2F4FFABB3A2F4FFBBA392E4EFCBA35294AFDBA332849FFBA2F2444
00BC7B5FB201BC7A5FB202BC7A5FB204BC8266B906BC876BBE07BC876BBF09BC876BBE0ABC8569BD0BBC8569BD0DBC7A5FB20EBC775CAF10BC886BC1
12BC6F52AA13BC795CB214BCA181D816BC9E7ED917BCA686DD18BCCBB0F11ABCC7ABF01BBCC5A9EF1DBCAC8CE31EBCB292E61FBC9372CF21BC8565C4
22BC7757B524BC9371D125BC7151B026BC7B5BBA28BC7152B129BC6E4EAD2BBC8664C52CBC8564C42DBC8160C02FBC8B69CA30BCA17EE032BC9674D5
33BC9573D435BCC7A9F436BCD1B4F938BCBA9AEE39BCB796EC3BBCC3A4F23CBCBF9FF03DBCB999ED3EBCBA99EE40BCBC9CEE41BC9E7CDD43BCBD9DEE
44BCB999EC46BC8160C147BCA481E148BCB898EC4ABCBC9CEE4BBCD0B3F84DBCE1C7FF4EBCDABFFD50BCC5A6F351BCC4A5F253BCD0B4F854BCA986E3
56BC9674D557BC916ED058BC694AAA59BC5A3B9B5BBC6041A15DBC8362C25EBCAD8BE560BC8866C661BC8E6CCD63BCBA9AEB64BCAC8BE465BCB191E6
67BC9F7DDC68BC9E7DDA69BC7E5EBD6BBC8969C66CBC9573D16EBC6243A16FBC694AA871BC9371D072BCB798E874BCC1A3EC75BCA07EDB76BC9371D0
78BC9F7ED979BCB495E57ABCB394E47CBC9271CF7DBC9F7DDA7FBCAB8BDF80BCA685DD82BCA382DB83BCA686DC85BCA787DC86BCAD8EDF88BCB89BE4
89BCB79AE38ABCBEA2E68CBCC2A6E88DBCB99DE38FBCBDA1E590BCB194DF92BCA384D792BCA384D794BCAE91DC96BCC0A5E497BCBBA0E199BCBDA3E2
9ABCBDA3E29BBCB79BDE9DBCB498DC9EBCB79CDEA0BCB296DAA1BCB89EDDA3BCB095D9A3BCB095D9A5BCB69CDBA7BCB89EDBA8BCBDA4DDAABCC1AADF
ABBCB79ED9ACBC8466BBAEBCA084CDAFBC8F72C2B0BCA98FD1B2BCB097D3B4BC8D70C0B5BC8668BAB6BC684C9EB8BC977CC4B9BCAE95CFBBBCA289C7
BCBC7C60AEBDBC8569B7BFBC9F86C5C0BCA68EC8C1BC9C83C3C3BCA892C8C4BCA891C7C6BCA089C2C7BC967DBDC9BC6B519DCBBC9077B7CCBC7257A2
CDBC694F9ACFBC8067ADD0BC9E89BBD1BC9C86BAD3BC8D77B1D4BC6D539BD5BC70579DD7BC71589ED8BC684F95DABC553E82DBBC533D80DDBC453071
DEBC523C7DE0BC816CA1E1BC6A5491E2BC5D4785E4BC85739FE5BC816F9CE7BC806F98E8BC7D6C96E9BC786691EBBC685686EDBC6C5D83EEBC5C4C78
EFBC5A4C71F1BC453A56F2BC483D58F4BC4A4059F5BC4C4259F7BC4B4159F8BC493F58F9BC423754FBBC3F3352FCBC3A2F4FFEBC3E3352FFBC3B3050
00BE8266BA02BE876BBE03BD8468BB04BD876BBE06BE8569BD07BE8569BC08BE8468BB0ABE785CAF0CBD775CAF0CBD775CAF0FBD7156A910BD9375CB
11BD8E70C713BE8567BF14BD6E51AA15BE664AA317BD9C7CD519BDC5A9EE1ABDC4A8EE1BBDD0B5F41CBDBA9CEA1EBDB596E820BE8465C120BD7354B2
22BE7757B524BD8262C125BE8564C326BE6D4DAC27BD7555B52ABE7555B52BBD7252B22DBD7F5EBE2EBE7252B22FBE6A4AAA30BE7050B032BD8463C4
33BD7D5CBD35BD8D6CCA36BDAA88E337BE8F6ECE39BDC5A6F33ABEAA88E63CBDC9ABF53DBEC3A4F23EBEC4A6F340BEB391EA42BD9C79DA43BD9775D4
45BEBFA0F046BD9472D248BEB898ED48BEB898ED4ABEBB9BEE4BBDCAACF54DBDCEB1F74FBDC7A9F44FBEC7A9F451BDC3A4F153BDC7A9F454BDBB9CED
56BEB797EA57BE8E6DCC59BE9D7ADB5ABD6041A15BBE6243A35DBD7757B75EBE7857B75FBE9270D161BE9A78D762BDB696E864BDA07EDC66BE6647A6
67BD6F4FAE68BE6243A269BD7858B76ABE6B4CAB6CBD7353B26EBE9A78D76FBD7353B270BE7353B272BEA786DE73BEC1A3ED75BEC0A2EC76BEC4A7EE
77BD8B6AC879BDB090E37ABDB394E57CBDBA9DE67EBEAF91E17FBE9877D481BDC6AAEC82BDB89BE683BDC2A6EA84BDB091E186BEAC8DDF87BDC0A4E8
89BEB89BE48ABEB79AE38CBDA889DB8DBDA383D88FBD9C7BD490BDA485D891BEA889DA93BDCDB4EC94BDC6ADE896BDC8AFE897BEAF92DC98BEBDA2E2
9ABDB397DD9BBE9E7FD29DBDAD91D99EBDBA9FDFA0BDB59ADCA1BDBAA1DEA2BEC3ABE2A4BEBDA4DFA5BDB49ADAA6BDBBA2DDA8BDB69CDAA9BDBCA3DC
ABBE9779C9ACBD9E81CDAEBEAC92D2B0BEA58ACFB1BDA78CCFB2BEA88DCFB3BE765AAAB5BD7457AAB6BD8164B6B8BDBDA7D7B9BEB49DD2BBBD7C5FB0
BCBE7458A9BDBE9F86C6BFBEA38BC7C1BDA890C9C2BEAE97CBC3BE9F87C3C4BDA68FC6C6BD967DBDC8BD9076B9C9BD6E54A0CBBD856BB2CCBD6D539D
CDBE5F4690CFBE937CB7D0BD9F8ABCD1BE9079B4D3BD8269AAD4BE664E95D6BD6F569CD7BD674E94D9BD61498EDABD5B4488DBBD533C7FDDBD4F397B
DFBD7A649DE0BE695291E1BD624C8CE2BD705B95E4BD7E6B9BE5BE87769EE6BD8A799EE8BE786692EABE6C5A89EBBD6A5987EDBD685880EEBD605178
EFBE4C415EF1BE463C57F2BE463B57F4BE463C57F5BD4A4159F6BE493E58F8BE4A4059F9BD4B4159FBBE4B4159FCBE493F58FEBD3A2F4FFFBD3B2F50
00BF876BBE01BF886BBF03BF876BBF04BF8669BD06BF8468BC07BF7D61B408BF785DB00ABF755AAD0BBF7257AA0DBF775CAF0EBF7B60B310BF8367BB
12BF7C5FB513BF896BC314BF7B5DB615BF7356AF17BFBFA4E918BFC6AAEE1ABFBB9DE91BBFCCB1F21CBFC4A8EF1EBFB595E71FBFC7AAF121BF8564C3
22BF7C5CBB23BF7051AF25BF6C4DAB27BF6D4EAC27BF6D4EAC29BF6849A82BBF7656B62CBF8968C82EBF6F50AF2FBF6748A731BF7B5ABB32BF6D4EAE
34BF7353B435BF6D4DAD36BF7353B437BF7F5EBF39BF7D5CBD3BBF9673D53CBF9371D33DBEC3A4F23FBFCAACF640BFBC9CEF42BFBD9DEF43BFC5A6F3
44BFAF8EE846BFAB89E547BEB998ED49BFB898ED4ABFBD9DEF4CBF9976D64DBED0B3F84FBFC2A3F250BFC1A1F151BFC5A7F353BFCBAEF654BFCAADF5
56BFC8AAF457BFCBAEF458BE8B69CA5ABF9F7CDC5BBF7857B85CBF583A995EBF5F40A05FBF7353B360BF7B5BBB63BF6445A464BF6C4DAC65BF6445A4
67BF4C2E8C68BF583A996ABF6B4CAB6BBF5B3D9B6DBF6445A36EBF7C5CBA6FBF9371D070BF8766C572BF8D6CCB73BFB393E575BFBD9FEA76BFBB9DE9
78BF8363C179BFA685DD7BBFAF90E37CBFAF90E27EBF9474CF7FBFA787DC81BF9A78D582BF9573D083BF9A78D685BF9877D286BF9574D087BF9E7DD7
89BFA484DA8ABF9C7BD58CBFA282D88DBFA788DB8FBFA080D690BFAF92DE91BFB396E093BFAD90DC94BFAF92DD95BFA98BD997BFA182D598BFB093DC
9ABFA688D69BBFA283D49DBFB69BDE9EBEB297DB9FBFB59ADCA1BFB297DAA3BFB399DAA4BFAC91D7A5BFB297D9A7BFBDA5DEA8BF9273C8A9BF9F82CE
ABBF9B7ECCACBEAB90D3AEBFA78CD0AFBFA287CEB1BFB096D4B2BF8F72C1B3BF7154A7B5BE7054A6B7BFAB93CFB8BFAD95CFBABF8668B9BBBF6C50A1
BCBF8265B5BDBFAD96CDBFBF9C83C4C0BFA189C6C2BEAE97CBC3BF9C83C2C5BF9980BFC6BF8F75BAC8BF7D62ADC9BF8066AFCABF896FB4CCBF6F55A0
CDBF5D448ECFBF9F8ABDD0BF9E88BBD2BF957FB6D3BF9883B7D4BF7359A0D6BF695096D7BF775EA2D9BF664E92DABF553F82DCBF432E70DDBF574281
DFBF78629DE0BF5D4787E1BF6E5894E3BF654F8CE4BF786598E6BF766394E7BF736092E8BF725F8FEABF6D5C89EBBF6A5985EDBF66587CEEBF5D516E
F0BF4B3F5EF1BF4B405CF2BF493E59F4BF453B57F5BF443A56F6BF463B57F8BF493F58F9BF4B4159FBBF4C435AFCBF4C4259FEBF493F58FFBF423754
00C08569BD01C0876BBF03C17E63B604C1795DB105C07E62B507C17358AB09C17459AC0AC17A5FB20BC0765BAE0DC07E62B60EC18B6EC20FC0866ABE
11C09578CD12C08063B914C0896BC316C07A5CB616C07A5CB618C17A5CB41AC0B394E51BC0CCB1F21CC0CBB0F21EC1CBB0F31FC0C4A7EF21C09070CC
22C18464C224C06F50AE25C16C4DAB26C06C4CAB28C06D4EAD29C07050AF2AC17353B22CC07D5DBD2EC06B4CAB2FC06B4CAC31C07D5DBD32C07857B8
34C08765C634C18E6CCD36C06B4CAC38C07353B339C16344A43AC16243A33BC16949A93DC19371D23EC0A583E140C19D7ADC42C1D1B4F943C0BE9EF0
44C1BFA0F046C09D7ADA47C09371D349C0B594EB4AC0B998ED4CC09D7ADB4DC0BC9CEE4FC1B493EB50C0C1A2F152C0C8AAF452C0C8AAF454C0CCAEF6
55C0C6A8F357C1C8AAF459C09775D359C09775D35BC1916FD05DC17454B45EC06041A15FC06B4BAB61C06243A262C06344A364C04B2D8C65C1492C8A
67C058399868C06344A36AC06B4CAA6BC17050AF6CC17151B06DC06546A46FC07B5AB971C07151B072C08060BF74C0AF8FE475C1B89AE877C1B99AE8
78C08A69C879C09C7AD77BC1B495E57CC0BFA2EA7EC0B496E57EC0B496E580C0906FCC82C1AD8EDE83C0AB8CDE85C0A07FD886C18665C288C1A282D8
88C0B89BE48AC09474CE8CC0B497E18DC0BEA3E68FC18B6CC490C08D6CC792C1B093DE93C0A485D895C0AC8EDB95C0AC8EDB97C19676CE98C19171CA
9AC0BBA0E19BC1B297DC9DC1A689D69EC0B397DC9FC19878CEA1C0BDA4E0A2C19576CCA4C0B398DAA5C0C0A7E0A7C19476C9A8C1987ACCAAC19578C8
ABC09E82CCACC1A88DD2AEC1A489CFAFC09D80CBB1C0A68BCEB2C07255A8B3C064499BB5C0AB92CFB6C0967AC5B8C0876BB9BAC1896DBABAC0614697
BCC1A990CBBEC0A188C7BFC0A991CAC0C09F86C5C2C0A992C9C3C0A68FC7C5C09E87C2C6C09981BFC7C0977EBDC9C0856BB3CAC08368B2CCC1553D87
CDC05B428CCFC09B84BAD0C0A18DBDD1C19882B8D3C09984B7D5C070579DD5C070579DD7C0856DAAD8C0765EA0DAC0473174DBC1735C9ADDC07E69A2
DFC0604A8AE0C05B4585E1C05E4787E2C0685291E4C1806E9CE6C06F5B90E7C16A568CE8C0655189EAC16C5B87EBC1685782ECC061507CEEC0544966
F0C04E4361F1C14F4262F2C04B405EF4C0493F59F5C0463B57F7C0453A56F8C1453A56F9C1453A56FBC1473D57FCC04C4259FEC04C4259FFC04B4159
00C1866ABD01C27F64B703C2775BAF04C1795DB106C1755AAE07C27358AB08C2785DB00AC28165B90CC2876BBF0DC29074C80FC19376CB10C2977ACE
11C29376CB12C29578CD14C18E70C816C19B7CD417C2C1A6E919C28F71C81AC2BEA2EB1BC2BC9EEA1CC2D2B8F51EC1CBB0F31FC2BEA0EC20C1DEC5FC
22C29171CD23C18D6CCB25C27959B827C27555B428C2694AA829C27B5BBA2BC16C4CAC2CC17253B22EC16C4CAC2FC26A4AAA30C27252B232C18866C7
33C29472D334C18E6CCD36C26F4FAF38C25A3C9B39C26343A43AC27555B63CC25F40A03EC1AB89E63FC29C79DB40C19D7ADC42C2B898ED43C1C2A3F2
45C2B290EA45C2B290EA47C2C1A1F149C2B291EA4AC2C0A0F14CC2B695EB4DC2B695EA4FC2BA9AED50C2C4A6F352C2C4A6F352C2C4A6F354C2C1A2F1
55C2BC9CEE57C1C8AAF458C2D7BBFB59C2DABFFD5BC29A78D65CC1A07EDC5EC29F7CDE5FC18260C161C28361C262C27857B764C25B3C9B65C26344A3
67C27252B268C16A4AA96AC28564C46BC27E5DBD6DC26445A46DC26445A46FC26344A271C27051AF72C2593B9973C27D5CBA75C2A988E176C2B798E8
78C2B090E47AC2C2A5EC7AC2C2A5EC7CC29D7BD87DC2C0A3EB7FC2B192E380C1AB8BDF82C2B293E383C2AF90E185C2BA9DE686C2B597E387C2AA8ADE
89C2AB8CDE8BC2B598E28BC2B598E28DC2BEA3E68FC2AE90DD90C29373CA92C29C7CD393C29576CC94C28E6FC596C28B6BC497C29676CD98C29E7FD1
9AC29E7FD29BC29474CC9CC1AA8DD89EC19879CDA0C19C7DD0A1C29F81D1A2C2A184D2A3C29C7ECFA6C1A589D3A7C2AD92D6A8C2A184D0A9C2A386D0
ABC18B6DC1ADC1A58AD0ADC2A287CFB0C28063B5B1C26D50A4B2C24E3486B3C15C4193B5C2AB92CFB6C2AD95D1B8C28064B3B9C2876ABABAC2977CC4
BCC2AF97CFBDC2B098CFBFC2A087C6C0C2967BC0C2C2967CBFC3C1A088C4C5C29980BFC6C29880BFC7C27055A1C9C2765BA7CAC28369B0CCC1553D87
CDC1745AA4CEC28970B2D0C28C74B2D1C29E89BBD3C2917BB3D4C28D77B1D5C28068A9D7C1816AA8D8C25A4287DAC28A76A9DCC2624A8DDCC2624A8D
DEC2473272E0C2543F7EE1C26F5896E2C27D699CE4C2715C94E5C1735F94E7C26C598DE8C169558AEAC26D5D87EBC2665680ECC25C4D74EEC15A4F6A
EFC1554967F1C2544866F2C2504463F3C24E4262F5C24C405EF6C24C405DF8C2473C58F9C2453B57FBC2453B57FCC2443A56FEC14C435AFFC24C4259
00C3795EB102C3765BAE03C37359AC05C37257AA06C47E63B607C37B60B309C38367BB0AC3866ABE0BC38E72C60DC39B7ED20FC4977ACF0FC39477CB
11C3997CD013C3987BCF14C48468BC16C49D7ED617C3B699E518C39575CF1AC4A484DB1BC3BDA0EA1CC3BD9FEB1EC3C9ADF11FC3CAAEF221C3BA9CEB
22C3BEA0EB23C39170CE25C38F6DCD26C37354B228C36F4FAE29C37E5DBD2BC36B4CAB2DC37757B72EC37454B42FC36949A931C37C5BBC32C37857B8
33C38F6DCE34C39471D336C36243A337C36D4DAE39C37C5BBC3BC37252B23CC37D5CBD3DC37151B23FC38866C840C39371D342C3B08FE943C3A885E5
44C4A27EE045C3C4A5F347C3B290EA49C3AC8AE64AC3AC8AE74CC3B898ED4DC3BD9DEF4EC3BC9CEF50C4CDB0F751C3D2B5F953C4C7A9F454C3BC9CEE
56C3B998EC57C3CDB0F659C3CEB1F75AC3CBADF55CC3D0B4F65DC39C7AD95EC39471D35FC39A77D861C37E5DBD63C37C5BBC64C36445A465C36041A0
66C47353B268C38564C46AC37E5DBD6AC37E5DBD6CC36C4CAB6EC35D3E9C6FC36142A070C39C7AD972C34B2E8B74C38B69C875C3B090E476C3A381DE
78C3B596E67AC3BEA1EB7AC4B799E77CC4B99BE87DC3A585DD7FC4B597E580C3C0A3EA82C3B89BE683C3B193E284C4B597E486C3BA9DE687C3B192E1
88C4B99CE58AC3BB9FE58CC3B79AE38DC4B598E28FC3B194DF90C3B396E091C4A687D993C3AB8DDB94C3AC8EDB95C3AF92DD97C3A88BD798C39071C6
9AC38C6EC39CC38E70C59DC38D6DC59EC3896AC0A0C38264BBA1C38E70C4A2C39172C7A4C3A88BD4A5C39677CBA6C39C7ECDA9C38466BAAAC39A7DCA
ABC3A286CFACC3B096D6AEC3B79FD9AFC3A88ED0B1C45F4496B2C35A3F92B4C3896CBCB5C3AF96D2B6C3B098D2B7C46A4FA0BAC3A289C9BBC3B39CD1
BCC3B49ED1BEC3A68DC9BFC39E85C5C0C3A188C6C2C39075BDC4C3A28AC4C5C39980BFC6C4694E9BC7C37257A4C9C3795EA9CBC3684E99CCC3644A95
CDC4695099CEC38970B2D0C38D76B1D2C39781B7D3C3846CADD4C3876FADD5C37F66A9D7C3624B90D9C3745C9DDAC37A63A2DBC35E478ADDC4584283
DEC34D3778E0C3695292E1C3826E9FE3C3796699E4C3766296E5C3746094E7C36C598DE8C3705E8CEAC3675682EBC366567DEDC35C506EEEC35E526E
EFC35C516DF1C35C516BF2C3574C68F3C3534766F5C34F4362F6C34D4160F8C44D415FF9C34A405BFAC3463C57FCC3453A56FDC3463B57FFC3473D57
00C57257AA02C5765BAE03C47056A805C47B60B306C58569BD07C58A6EC208C4866ABE0AC49578CC0BC5977ACE0DC59578CC0EC49376CB0FC59F81D6
11C49E80D512C59F82D614C59275CA15C56F54A917C4BA9EE718C4AA8ADF1AC59D7DD61BC5C1A5EC1CC4B799E81EC4C5A9EF1FC4CCB0F321C4B090E5
22C4BC9DEC24C5B697E925C5B797E927C58C6BCA28C47758B729C57757B62BC55D3E9D2CC57D5CBC2EC46E4EAE2FC57757B730C57655B532C48766C7
34C48A68C935C56F4FAF36C55C3E9D37C55A3B9B39C56748A83AC56A4AAA3CC57E5DBE3DC47352B33FC57150B140C57A5ABB41C5906DCF43C59D7ADB
44C59D7ADD46C5C0A1F147C5B897ED48C5CEB0F84AC48968C84BC4A07EDE4DC4BD9DEF4FC5D0B3F84FC5D0B3F851C5AE8CE752C5CAACF554C5CAACF5
56C5B897EC57C4C3A4F258C5C7A9F35AC5C8AAF45BC5CBAEF55DC5D1B5F85EC4C8ABF25FC5C4A7F061C48C6ACB62C58766C664C57B5BBB66C47353B2
67C47756B668C57756B66AC57C5BBB6BC47757B66CC57050AF6EC55739976FC45C3E9C70C59A78D872C45A3C9973C58564C374C59675D276C5AA89E1
78C5BB9DE979C5C0A3EC7AC5AA8AE17CC5AF8FE27DC5CAAEF07FC5B99BE680C5AE8FE182C4C8ACEE83C4B99BE685C5AD8EE086C4C5A9EB87C5B79AE4
89C5B699E38AC4BEA2E78CC4B99DE48DC5B092E08EC4B89BE390C5B89CE391C4A687D993C5AA8CDA94C4A182D696C5AD8FDB97C4B195DD99C4A88AD8
9AC5A587D79CC5B195DC9DC5B195DB9EC4AB8ED8A0C5A78AD6A1C5AE92D9A2C49274C7A4C5B79DDCA5C5B69CDCA7C5AF95D7A8C5AC90D5AAC49F82CE
ABC49D80CDACC4A185CEADC5A68CD0AFC48C6EC1B1C45F4496B2C58568B8B4C49A7EC8B5C59174C3B6C58F73BFB8C5AB93CDB9C5B29BD2BBC4C4B0DA
BCC4BAA4D4BEC4B099CEBFC4A38BC7C1C49277BEC2C49C83C3C3C4A189C4C5C5694F9CC6C5694E9BC7C5795EABC9C5896FB6CAC4866CB3CBC4795FA9
CDC4695099CFC49078B5D0C58E77B3D2C49983B8D3C58971AFD4C57E65A9D6C56B5397D7C5594186D8C560488DDAC45B4488DBC4594385DCC4574183
DEC4463171E0C5816DA0E1C5745F98E3C4756197E4C5715C93E5C5796695E7C4715F8EE8C5715F8BEAC565567DEBC45E4F74EDC5594C6FEEC55B4D6F
EFC55C4F6FF0C55C506EF2C55D516DF4C4554A67F5C4524665F6C44F4362F8C44D415FF9C44B405EFAC54C415FFCC54C425DFDC5493F59FFC4463C57
00C67459AC01C67A5EB202C67C61B405C6876ABE05C6876ABE07C6987ACF09C6987BCF0AC69477CB0BC69477CB0DC69E80D50EC69E80D510C6A083D7
11C69A7CD113C69376CA14C69679CD16C68D70C517C69476CD18C6BEA2E81AC68E6FC91BC6A788DE1DC6BB9EEA1EC6C6AAEF20C6C9ADF121C6C2A5EE
22C6B293E724C6C0A2EE25C6BC9EEC27C6A280DE28C68F6DCD2AC67A5AB92BC67E5EBD2CC66849A82DC68867C72FC67E5DBD31C66C4CAC32C68C6ACB
33C68261C135C67252B336C66E4EAE38C66B4BAB39C67252B23AC67151B23CC68463C43DC68362C33EC67B5ABB40C6704FB042C69471D343C69573D5
44C6906ED045C6A684E347C6C5A7F348C6CDAFF74AC6C7A8F44CC68463C34DC6AF8EE64EC6B493EB50C6DCC0FE51C6CCAEF652C6B797EC54C6C6A8F3
55C6C0A1F057C6C1A2F058C6BB9CEE59C6C1A2F05BC6CCAFF65CC6CDB0F65EC6C9ABF45FC6BE9FEE61C69271CE62C6A583E064C67554B465C67151B0
67C67454B368C67555B569C67353B36BC68362C26CC67D5CBC6EC65A3B9A6FC66244A270C68E6DCC72C65F419E73C68362C175C6BB9CEA76C6BB9DEA
78C6C4A7EE79C6C3A6ED7BC69776D17CC6A685DC7DC6B091E37FC6B798E680C6C9ADEE81C6C5A9EC83C69E7ED785C6A282D986C68C6BC787C69E7ED6
89C6B295E18BC6AD8EDE8CC6AE90DF8DC6A788DB8FC6B69AE290C6A283D791C69271CC92C68162BC94C68B6BC595C68B6BC497C6C0A6E499C6A78AD6
9AC68D6EC49BC6AE92DA9DC6C7AEE69EC6BEA4E2A0C6A88BD6A1C6B195DAA2C6B69BDCA4C6B59ADBA5C6B095D8A7C6B89FDCA8C6B095D7A9C6AD93D6
ABC69F82CCADC68365BAAEC67659ADAFC663479AB1C69174C4B2C69679C5B4C6896CBDB5C67C5FB1B6C64B3182B8C6B098D1B9C6B098D1BBC6A48BCA
BCC6B099CFBDC6A188C8BFC68E72BDC0C6A58DC8C1C6A188C5C3C67459A7C5C6624895C6C66C519EC8C6866CB4C9C6957CBBCAC6785DA9CCC6755AA5
CDC6937CB7CFC67D63A9D0C69F8ABCD1C6A08BBCD3C68D76B1D4C6866EADD6C6755DA0D7C66A5197D9C660498DDAC6513A7DDCC6543E80DDC65B4585
DEC676619BE0C6715B98E1C6766099E3C6715D94E4C67B6897E6C6715F8FE6C6715F8FE8C6675585EAC6605276EBC65C4E72EDC6584A6FEEC6574A6E
F0C65D5070F1C6594C6DF2C65D516EF4C65C516DF5C65D526CF7C6584C69F8C6544866F9C6504363FAC64F4362FCC64C405FFDC64C415DFFC6483D58
00C77B60B301C78065B803C89477CB04C78E71C506C79B7ED307C89376CB08C89477CC0AC7977ACE0BC89E81D50DC8A184D80EC7A082D710C89376CB
11C79376CA13C79275C914C78B6EC215C7866ABE16C78E72C618C79275CA1AC8AE91E01BC88B6CC61DC7B091E41EC7B698E81FC8C1A4ED21C8CAAEF2
22C7B697E824C8AE8DE525C7CEB2F526C7C8ACF228C8B899EA2AC77F5EBE2BC88160C02CC88665C52DC87C5BBB2FC77A59B930C86849A832C86546A6
33C86848A835C86647A636C76E4FAF37C76F4FAF39C77B5BBC3AC88260C13CC78D6BCC3DC7815FC13EC87A59BA41C87B5ABC41C77353B443C79471D3
44C79471D346C8B190E948C7D6BAFC49C8C8A9F54AC8B594EB4CC77D5CBD4DC88C6ACB4EC7C5A7F350C8B797EC51C8A785E353C8A886E254C7CBAEF6
56C8CEB1F757C8BB9BEE58C7BC9CEE59C8B797EC5BC7CDB0F65DC7CBAEF55EC7C9ABF45FC7CCAFF561C7C6A9F262C79D7CD863C78A68C965C88160C0
66C89270D068C8916FCF6AC88E6CCC6BC8A483DD6DC88463C36EC76647A570C75C3D9B70C75C3D9B72C78160BF73C88E6DCB75C7A07EDB76C7AF90E2
78C79D7BDA79C87858B67BC88261BF7CC77353B17EC87454B27FC87657B480C87859B682C79F7FD783C88262BF84C8A383DA86C7B395E387C7AE90DF
89C7AB8CDD8AC8B092E08CC88F6FCA8DC7BB9EE58EC87859B48FC7B395E091C7B498DF93C8A587D894C8AD90DC96C78E70C597C88162BA98C88E70C5
9AC7A486D49BC8A182D49DC8AD90D99EC7B99FDF9FC89D7ED1A1C8B79DDDA3C89072C5A4C88F71C4A5C7AC90D6A6C7B095D8A8C8987ACAA9C8997BCC
ABC86B4FA4ADC8694E9FAEC8977BC6AFC89175C3B1C7A084CCB2C79A7DC9B3C7A084CBB5C88F73BEB6C77B5EB0B8C7AA91CEB9C8B9A3D5BAC7B29AD1
BCC7A187C8BEC8987DC2BFC8967CC1C0C88266B4C2C8604694C3C7583E8CC4C7614794C6C86F54A1C8C78C72B7C9C78267B1CAC77A5FABCBC87156A1
CDC88A72B3CFC79781B9D0C7957EB7D2C8947EB5D3C78B74B0D4C7876FADD5C78B74AED7C8755CA1D9C7735B9DDAC75E478ADBC85E4889DCC7533D7D
DEC8826DA2E0C7725C98E1C77B679BE2C7776398E4C7735F93E5C76E5B8FE7C76A5889E8C86C5D83EAC7615376EBC7605375ECC8605376EEC7594B70
EFC8594B70F1C75A4D6FF3C85B4F6FF3C75B4F6EF5C75D526EF6C85F536FF8C85D526DF9C7564A68FAC85A4E6AFCC8514564FEC74B405EFFC74B405D
00C9896DC101C99174C803C99B7DD204C9987BCF05C99477CB07C9987BD008C99D7FD40AC99F81D60BC9A082D70DC99275CA0EC99376CA10C99174C9
11C89679CE13C98569BD14C98165B915C97B60B316C9785DB118C9BFA6E719C9987AD11BC88B6CC61DC8A080D91EC9AF90E31FC9B496E621C9D3B8F6
22C9D6BCF824C9AF8FE525C9B090E627C9C7AAF228C9C1A4EF29C9BC9DEC2BC99270D02CC98D6CCB2DC97F5FBE2FC97757B631C97757B732C97A5ABA
33C96D4DAD35C96647A736C86C4CAC38C97D5CBC39C97353B43BC87E5DBE3CC96C4CAC3DC96F4FAF3EC87A59BA40C97F5EBF41C98564C543C9A27FE0
44C99F7CDE46C9BD9DEF47C8BFA0F048C9C2A3F24AC9B08EE94CC99673D54DC98D6BCC4EC99673D450C9CDB0F751C9B998ED53C9AD8BE754C9BD9EEF
55C9CBADF657C9BB9BEE58C9B392EA59C9B190E95BC9B898EC5DC9BB9CED5EC9C6A9F360C9C3A5F161C9D2B6F863C9BFA0EF64C9B696E965C98161BF
66C97C5CBC68C9B899E86AC88E6CCC6BC99371D16DC97050AF6EC97555B46FC95D3E9C71C952359272C99371D074C99977D675C97050AF76C97A5AB9
78C96E4FAD79C97C5CBA7AC97555B37CC96C4DAA7DC960429F7EC95B3D9980C9492D8881C94C2F8B83C88262BF85C8A889DD86C97A5AB688C98464C0
89C98B6AC78AC98161BD8CC97859B58DC97253AF8FC97052AC90C97354AF92C97E5EB993C97859B494C97152AC95C97052AC97C961449D99C9684AA3
9AC97556AF9BC9795AB29DC8AD90D99EC9BAA0E0A0C99C7ECFA1C99A7CCEA2C9997ACDA3C9A386D3A5C99374C9A6C98F71C5A8C97558ADA9C9694CA1
ABC98567BAACC9A88ECFAEC9AB90D3AFC9B49BD7B0C9AA90D2B2C9A58ACEB4C96F53A5B5C9AB91D0B6C89E83C9B7C9A187CAB9C9B098D1BAC9AE96CF
BCC9997EC4BEC99074BDBFC97E62B1C1C9614695C2C8604694C3C96E53A1C4C87256A4C6C86F54A1C7C9896EB6C8C9755AA6CAC97C61ADCCC99A84BC
CDC98970B3CFC99F8ABCD0C99882B8D2C9957FB6D3C8947FB5D4C97B62A6D6C9674F95D7C8755CA1D9C961498DDAC9675092DBC98772A7DDC98C79A8
DEC8826DA2DFC98875A3E1C97C689BE2C9776397E4C9725F91E6C8776690E6C9715F8CE9C94E3E6CEAC9564672EBC95B4B74ECC95C4D74EEC9605375
EFC95D4F73F1C9594B70F2C958496FF4C95B4D6FF5C85C506EF6C95A4D6DF7C95D516FF9C95C516DFAC95D526CFCC8514564FEC9504463FFC94E4262
00CA977ACE01CA9C7ED303CA9679CD04CA9376CB06CA9A7DD107CA9F81D609CAA082D70ACAA183D80BCB9376CA0DCB9074C80FCB876ABF10CA8A6EC2
11CA866ABE12CA8468BC14CA7B60B415CA775CB017CA8064B819CAB89CE519CAB89CE51BCA9B7CD51DCA8D6DC81ECA9273CC1FCBB496E521CAC9ADF1
23CAC4A8EF23CAC4A8EF25CABC9EEC26CABB9CEB28CAC0A2EE2ACAC1A3EF2ACAC1A3EF2CCA9170D02DCA9472D22FCA7A5ABA31CA7E5EBE32CA8563C4
33CA7757B735CA6647A636CB5F41A038CA7555B539CA906ECF3ACB916FD13CCA6F4FB03DCA7252B33FCA7857B840CA7554B542CA916ED043CAA886E4
44CA8E6CCE46CACBADF647CAC6A8F449CBC2A3F24ACAB998ED4CCA926FD14DCA8463C44ECA8A68CA4FCA9371D251CAC2A3F253CAA482E154CAA987E3
56CAC7A9F457CAB999ED58CAB392EA59CAB796EB5BCAAC8AE65CCAAD8BE65ECBB695EA60CBC8ABF361CBCEB1F662CAC8ABF364CABFA1EF65CAB999EB
67CAC0A2EE68CBD0B4F66ACAC7AAF26BCA8D6BCB6DCB9B78D76DCB9B78D76FCA6748A771CA6647A572CA5F409E74CA9674D375CA9170CF77CA6F50AE
77CA6F50AE79CA6B4CAA7BCB4427837CCA4D308C7DCA472A867FCA42268180CB43278281CA45298483CB42268184CB4C2F8B86CB52359087CA7152AE
88CA6C4DA98ACA5E409B8BCA6849A48DCA5538928ECA4F328C90CA7556B191CB62449E93CB6D4FA894CA6E50AA96CA6C4EA797CA6B4DA699CB8263BD
9ACB5B3E979BCB573A929DCA9577C89ECB6D4FA79FCB65489FA1CA8162BAA2CA7D5FB5A4CA674AA1A6CA583C91A7CA54398EA8CA6F53A6A9CA8567BC
ABCA8A6CBFACCB896AC0ADCA9A7DCAAFCBA185CDB1CB7C5FB2B2CA8B6EBEB3CA795CAFB5CA9376C4B7CB9D82C8B8CAA78ECDB9CBA48ACABBCA967BC3
BCCAA087C8BDCA9075BDBFCA604594C0CB7256A5C2CA6A509EC3CA694F9CC4CA694E9CC6CA886DB6C8CB9880BDC9CA8469B2CACB957DBBCBCA9078B8
CDCA9E88BDCFCAA490BFD0CBA08BBCD1CAA18DBCD3CB765DA3D5CA685096D6CB7960A3D7CA745BA0D9CA584185DACA8A75A9DBCA8D79AADDCA8A76A6
DECA6F5897DFCA8774A3E1CA7D6A9BE3CA715D92E4CA7A6894E5CA786891E7CA534371E8CB4A3969E9CA4B3B6AEBCA51416FEDCB574773EECA5C4D74
EFCB5C4D74F1CA5C4E72F2CA594B71F4CA57496EF5CB58496FF6CA5B4E6FF8CA5C506EF9CB594C6DFACA5D526EFDCB5D526DFECA574B68FFCA534765
00CC9477CB01CC9376CB03CC9C7FD304CC9E81D506CCA082D707CB9E80D508CC9779CE0ACB9174C80BCC9678CD0DCC8A6EC20ECC866ABE10CC8165B9
11CC7B60B412CC785CB014CC8064B915CB8064B817CC886CC019CBA88BDB1ACCB094E01BCC9475CD1DCC9878D21ECC8869C41FCC9B7BD420CCBB9EEA
22CC9878D223CCBB9DEA25CCC4A7EF26CCC6A9F028CBB697EA29CCB99AEB2BCCD3B7F82CCCCDB1F52DCCCBAEF42FCC9C7ADA30CC8463C332CB7555B5
33CB7858B835CC8161C136CC8664C537CC8160C139CB926FD13ACB916FD13CCC6C4CAC3ECC7252B23FCB8766C740CB7B5BBC41CC7454B443CC9D7ADC
44CB8C6ACC46CCC2A3F247CBCFB2F849CCC5A7F34ACCCCAFF74CCCAF8DE84DCB8F6DCF4ECC8A68CA50CCD0B4F951CCB797EC52CCBD9DEF54CCAA88E5
56CCD9BEFD57CCC2A3F159CCC6A8F35ACBC3A5F25BCCBC9CEE5CCCBC9DEE5ECBB695EA5FCCB797EB61CBCEB1F662CBCBAEF464CCAE8CE665CCA886E3
67CBCAADF468CCCAAEF46ACCD7BCF96BCCB99BE96CCB9270CF6DCC9875D56FCC6E4EAD70CB7B5AB972CC6445A373CC6142A075CC4F318E77CB7353B2
78CC583A977ACC492C887BCC4F318E7CCC5335927DCC4A2D897FCC52359180CB43278281CC53359183CC4E318C85CC45298486CC462A8587CC4A2D88
89CB6345A08ACC472B858BCB4428828DCC5A3D978FCC4F328C90CC60429C92CC6A4CA693CC6648A295CB62449E96CC7859B397CC7556B099CC7E60B8
9ACB5B3E979BCC7557AF9DCC6649A19ECC694BA3A0CC7052AAA1CC7557AEA3CB4D3187A4CC6A4DA3A5CC7053A7A7CB9375C7A8CB9F82CDAACC8768BE
ABCC8667BDACCB896AC0AECCA88ED1AFCC8A6DBDB0CB8164B6B2CC997CC8B3CBA085CAB5CC9D82C9B7CC977BC5B8CC9478C3B9CCA288C9BACC8A6DBB
BCCB7C60B0BDCC765AAABFCC7E62B1C0CC8164B4C2CCA992C9C3CC9C84C2C5CC9B82C0C6CC896FB7C7CC9C84C0C9CC9E87BFCACCAA96C5CCCCA08ABF
CDCCA38EC0CECC9781B9D0CC9B86BAD1CB9681B7D3CC6D549BD4CB6B5399D6CC6F579CD7CC745B9FD8CB6E569ADACC8B77AADCCC806BA2DDCB7B669F
DECB7C689EDFCB77629BE1CC5F4A85E2CC705D92E4CC807095E5CC6B5B86E7CB423362E8CC413161EACC50406FEBCC4B3A6AECCB4F3E6DEECC534270
EFCC5D4E76F1CC5C4D74F2CC605376F3CC615475F5CB58496FF6CC594A70F8CC594B6FF9CB594C6DFBCC5B4E6EFCCC5E526FFECC5C516DFFCC5D526C
00CD9679CD01CD9A7CD103CD9E81D504CD9F81D606CD9A7DD107CD8E72C609CD9578CC0ACD9073C80BCD8B6EC20DCD8569BD0ECD8165BA10CD7A5FB2
11CE8165B912CD7E62B614CD8166BA15CE8C6FC316CD8B6EC318CD8467BC1ACD896DC11BCDA98CDD1CCD8F70C81ECD9B7BD51FCD7B5DB721CDB394E5
22CDBFA2EC23CDA585DE25CDB899E927CDB99AE928CDB292E729CEB495E72ACDC9ADF32CCDD8BEFB2ECDC6A9F22FCD9877D531CD916FCF32CD7C5CBC
34CE7757B735CD7E5EBE36CD8E6DCD37CE8C6ACB39CD9270D13BCD805FC03CCD7858B83ECD7959B93ECD7959B940CD7757B741CD8160C143CE9774D6
44CDA582E246CDC6A7F448CDCAACF649CDC3A4F24ACDCCAEF74BCED1B4F94DCD9B79D84ECD815FC050CDC0A1F152CDB999ED53CDA581E254CDCCAFF6
55CDB493EA57CDC5A7F359CDC3A4F159CDC3A4F15BCDB494EA5CCEBF9FEF5ECDBA9AEC5FCDC4A6F161CDBA9AEC63CDAD8BE664CDA784E265CDA785E3
66CEAF8EE668CDC3A5F06ACDCDB1F56BCDCFB3F56CCD8665C56ECD8665C46FCD7757B670CD6445A372CD7151B074CE694AA875CD5D3F9C76CD553795
78CD4E318E79CD4E318E7ACD5A3C997CCD5B3D997DCD694AA77FCD583A9680CD53369282CD51349083CD56399484CD482B8686CD5A3C9887CD5E419C
88CD573A958ACD4D318B8BCD492D878DCE4529838ECD5F429C90CD6346A091CD60429C93CD5E419A94CD6F51AA95CE7A5BB597CD8767C198CD7B5CB6
9ACD8F6FC89CCD9878CE9CCD9878CE9ECD9577CBA0CD8A6AC2A1CD785AB1A2CD7254ABA3CE7658AFA6CD896AC1A7CD8466BCA8CD7F61B7AACD7A5CB2
ABCDA185CEACCD896BBEAECDA78CD0AFCD63479BB0CD6C4FA3B2CD8C6FBEB3CDA88ECFB5CDA78DCEB7CD9073C2B8CD886BBBB9CD7C5FAFBACD896CBB
BCCE8569B8BECD8A6DBABFCD9980C3C0CDA890C9C2CDAF99CCC4CD9F87C3C5CD8C71B9C6CD9178BBC8CDAD98C7C9CDA48EC2CACD9A83BDCCCDA48FC1
CDCD9C86BCCFCD9B85BAD0CD8B73B2D1CD8B74B0D3CD6F569DD5CD765DA2D6CD6C5399D7CD8771AAD9CD806AA5DACD8671A7DCCD7B659FDDCD7A649D
DECD7F6B9FE0CD6D5793E1CD715D93E3CD7D6C95E4CD72628BE5CD403060E6CD3E2E5FE8CD3F3060EACD453464EBCD4A3969EDCD4B3B6AEECE4A3A69
EFCD4F3F6DF1CD5A4B74F2CD5C4D74F4CD605375F5CE605376F7CD594B70F8CD584A6FFACD5B4E6FFBCD5C4F6FFCCD5A4E6EFECD5F546FFFCD5D516E
00CE9E80D501CE9E80D502CE9F81D605CF9275CA06CF9578CC07CF9073C708CF8A6EC20ACF8569BD0BCE866ABE0DCE8165BA0ECE7B60B310CF8064B8
11CE8165B912CF8468BC14CE876BBF16CE886BC017CF8468BC18CF8569BD1ACE8266BA1BCE896DC01CCF9A7DD11ECEA282DB1FCF9676D021CF8868C3
22CEB192E524CFBA9CEA25CEBB9EEA26CEB395E628CFB394E729CFAD8DE42BCEC5A7F12CCEBFA1EE2DCED5B9F92FCEC5A8F131CFBB9CEC31CE8564C4
34CE7757B734CE7757B736CE8665C537CF8B6ACA39CF7252B23ACF7C5BBC3CCE7857B83DCE7D5CBD3FCE7C5CBC40CE7E5DBE42CE8160C143CF9B79DA
44CE9977D946CFC6A8F448CEC4A5F348CEC4A5F34ACEC9ABF54CCFC5A7F24DCF9775D54FCFA07EDD4FCE9270D151CF9977D753CE9977D754CFAD8BE7
56CEBA9BEB57CFBC9CEE59CFBB9BED5ACFC7AAF35BCECAACF55DCFC2A3F05ECFBFA0EF60CFCEB1F661CEBA9AEC63CEBA9AEC64CEB190E765CFAD8BE5
66CFAA88E468CEC0A1EE6ACFBEA0ED6BCFCDB1F56CCF9D7BD76DCE6D4DAC6FCE6D4DAC71CF6445A372CF7252B173CE7151B075CF6F50AE77CF7152B0
78CF8261C079CF8867C67BCE6F50AE7CCE7353B17DCE7152AF7FCF7B5BB880CF7959B682CF694AA783CF60429E84CE4F338E86CE6345A187CE6547A2
89CE462A848ACF51348F8CCF5437918DCF5D3F9A8ECF7354AF90CF7657B291CE7153AD93CF7354AE95CE7A5BB595CE7A5BB597CE7557B098CF694BA4
9ACE7C5DB69BCE8464BD9DCF7456AE9ECF6F51A99FCF7153ABA1CF785AB1A3CE7658AFA4CF8667BFA5CF8C6DC4A6CF9273C8A8CE9071C6AACF9274C7
ABCE8A6CBFADCE8A6CC0AECF8366B8B0CFA084CCB0CFA084CCB2CF9B7EC9B4CF9F84CBB5CF977BC6B7CF8366B6B8CF8C6EBEB9CF876ABBBACF7155A6
BCCE8569B8BDCE8A6DBBBFCEAD96CCC1CF9F86C4C2CEA48CC6C3CF9076BCC4CEA28BC4C6CE937ABCC8CFA089C1C9CEA48EC2CBCE8F77B7CCCE9A83BB
CECF886FB1CFCE8870B1D0CE836AADD1CF765CA4D3CF6F569DD4CF6F579DD6CF8973ACD7CE8872AAD9CE7C65A3DACE8B77A9DCCF836FA3DDCF816DA0
DECF7A669CE0CF766297E1CF7B6997E2CF715F90E4CF443466E6CF3A2A5CE7CF3C2C5DE8CF3C2C5DEACF403061EBCE423262ECCE4B3A6AEECF503F6F
F0CF4B3B6AF1CE554471F2CE5E5076F3CF584873F5CF5C4D74F7CF605375F7CE5D4F73FACF594B70FBCF584A6FFCCF57496EFECF5B4E6FFFCF5C4F6F
00D0A082D701D09D7FD403D09275CA04D09578CC06D08B6FC307D08A6EC209D08569BD0AD08165B90CD0785DB10CD0785DB10FD08064B810D08367BB
11D0876ABF12D08B6EC314D08367BC15D08569BD17D08367BC19D0795EB219D0795EB21BD07156AA1DD0B499E11ED0AD8FE01FD09E7ED821D09777D2
22D09676D124D0A787DF25D0C7ABF026D0BFA2ED28D0C3A6EF2AD09978D52BD0AB8BE32CD0BB9DEC2ED0BEA0EE2FD0BC9DED30D0C5A8F232D0C2A3F0
33D0BC9DED35D09774D536D08766C638D07F5EBE39D07555B53AD07353B33CD07F5EBF3ED07958B93ED07958B940D07F5EBF42D0AD8AE743D08D6BCD
44D08765C746D0CAADF647D0CFB2F848D0C4A5F34AD0CCAEF64BD0BFA0F04DD08564C54ED08C6BCB4FD0BA9BED51D08E6CCE52D0BFA0F054D09978D6
55D09875D757D0CBAEF658D0C1A2F15AD0BA9AED5CD0C5A6F25CD0C5A6F25ED0C5A7F25FD0D4B8F961D0D6BBFA62D0D6BBFA64D0C6A8F265D0C4A6F1
66D0BEA0EE68D0B696E96AD0C3A5F06BD0D4B9F86CD0CBAEF36DD09A78D66FD05C3E9C70D06F4FAE72D07353B173D06143A075D06A4BA977D07B5BB9
78D08766C579D08968C67AD07F5FBD7CD06E4FAC7DD06C4DAA7FD08060BD81D06B4CA982D05C3E9A83D05C3E9A85D06E4FAB86D07354B088D07B5BB7
89D08161BE8AD06547A28BD06749A48DD08363BF8ED08465C090D07D5DB891D07F5FBA93D07F60BA95D07254AE96D07355AF97D07052AB98D063469E
9AD0694CA49BD0674AA29DD07052AA9ED07658B0A0D06D4FA7A1D062469CA3D061449BA4D06C4EA5A6D08162B9A7D08364BBA8D08365BBAAD0B8A0DB
ABD08F71C3ACD06A4EA2ADD07B5EB1AFD0B89FD8B0D0A98FD1B2D0A88ED0B3D0AB91D1B5D0765AACB7D0876ABCB8D07F63B4B9D0A188C8BAD07D60B1
BCD0A086C7BED0A78FCABFD0967CC1C0D09A81C2C1D0AD97CBC3D0957BBEC5D0A18AC3C6D0866CB4C7D0795FA7C9D0967DBBCBD08D74B5CCD0937BB8
CDD0876EB1CED08A73B1D0D0755BA3D1D0836BADD3D06A5298D4D08069A9D6D0856FAAD7D0856FA9D8D0907CADDAD078619FDCD0836FA2DDD0806C9F
DED07A669BE0D07A6898E2D05D4A80E3D03F2E61E4D03D2D5FE5D0443365E7D03C2C5DE9D03B2B5CEAD03E2E5FEBD03F2F5FECD0403060EED0433363
EFD04B3A6AF1D0493968F2D04C3B6AF4D0564672F5D05E4F76F6D05A4B74F8D0605376F9D0615476FBD05A4B71FCD0594B70FDD057496FFFD05B4E6F
00D1977ACF01D18F72C703D19578CC05D18A6EC206D1876BBF07D18569BD08D27B60B30AD17B60B30BD27F63B70DD18064B90ED17F63B710D1876BBF
11D18C6FC412D28568BD14D28569BD15D18468BC17D18266BA18D1765BAF1AD17055A91BD16F54A81DD18569BB1ED1B69AE31FD1A384DB21D19374CE
22D19B7BD623D29A7AD525D2B092E326D2A888E128D1CBB0F329D2CEB2F42BD18565C32CD1AD8DE42ED2B292E82FD2C7AAF231D2C6A9F232D2CAAEF4
34D1C6A9F334D2C1A2F036D18867C738D27B5BBA39D17454B33AD2805FC03CD17454B43DD17B5ABB3ED17959B940D17959B942D28B6ACB43D19371D2
44D18F6DCF46D1BB9BEE47D1C7A9F449D2B594EB4AD2A280DE4BD19A77D74DD28E6CCD4ED2B494E950D19270CF52D1B191E652D1B191E654D17E5DBE
56D1AD8CE557D1C9ACF558D1C8AAF45AD1C0A1F05BD1AB89E55DD1B494EA5ED1CFB3F75FD2CCAFF561D2A27FDF62D1C3A4F064D2CBAEF465D1D3B7F8
67D2C6A8F168D1C8ABF36AD2C4A7F06BD2C7AAF16CD2D6BBF86ED2B393E76FD17C5BBA70D29271D072D17354B274D15A3C9975D26C4DAB76D16244A1
78D29A78D679D28564C27AD18766C47CD28766C47DD28666C47ED18463C180D25C3F9B82D16647A483D156399485D14C2F8A86D2492C8787D25D409B
88D262449F8AD26749A48BD17B5CB78DD17253AE8FD27152AD90D27859B491D18464BF92D17354AE94D17455AF96D2785AB397D17254AD98D17153AC
9AD162459D9BD28263BC9DD17F60B89ED26F51A99FD17355ADA1D27C5DB5A2D27759B1A3D17153AAA5D17255ABA7D18F70C6A8D28E70C3AAD18E6FC4
ABD16E51A6ACD2987BC9AED1A388CFAFD1A88DD1B1D2A58BCFB2D1A88ECFB4D2967AC3B5D17E62B3B6D1775BADB8D2A187C9B9D2896CBCBAD28265B6
BCD1A890CBBED2967BC1BFD2A189C6C0D29E85C4C2D2A790C8C3D29E86C2C4D29178BCC6D2876DB5C7D17D62ACC9D18B72B6CBD2927AB8CCD28167AE
CDD1846BAFCFD2866EAFD0D2947EB5D1D18C75B1D3D28E78B0D4D18E78AFD6D27D65A5D7D18D78ACD9D28671A6DAD28874A6DBD18470A4DDD27E6A9D
DED27B679AE0D1736093E1D1665387E2D1423165E4D23B2B5EE6D23A2A5CE7D1423264E8D13C2C5EEAD13C2C5DEBD23C2C5DECD23C2C5DEED2403061
EFD23F2F5FF1D14F3E6EF2D24A3A69F4D14D3C6BF5D24C3C6AF7D2574773F8D15C4D74F9D25A4B74FBD2605376FCD15B4D72FED1584A6FFFD157496E
00D39578CC01D38F73C702D29578CD04D38569BD05D38266BB07D37B60B409D37A5EB20AD38165B90BD37F63B70DD3876BBF0ED38B6EC310D38367BC
11D28569BD12D38569BD14D38367BB15D3795EB217D37459AD18D27459AC19D36E53A71BD38064B81CD38569BD1ED39F81D71FD3A385DA21D38C6EC6
22D38A6BC424D38B6BC625D39677D026D39C7CD728D3AC8CE329D3AB8BE32BD3BB9DEB2CD38F6ECB2ED2B292E82FD3AC8BE530D2BA9BEC32D3BB9CEC
33D3B797EB35D2CEB2F636D3CDB0F638D3C3A6F039D3A989E13AD37B5ABA3BD38362C23DD28F6DCE3ED38D6BCC40D27F5EBF42D38866C743D38A69C9
45D3CBAEF646D3D3B7FA47D3C2A3F249D3C2A3F14AD38E6DCD4CD38765C64DD39C79DA4FD3906ECF50D3B18FE851D38A6AC753D37857B854D38463C4
55D3805FC057D3D0B4F858D3CCAFF65AD3C1A2F05BD3A482DF5DD3A481E15ED3A380E15FD3A886E260D3A280DE62D39875D664D3AD8CE666D3C7A9F2
66D3C7A9F268D2D0B4F66AD3C5A7F06BD3BFA1ED6CD3BC9DEC6ED3BFA1ED6FD3B798E971D3A483DD72D3805FBE74D3A788DD75D38C6BCA76D39371D0
77D39E7CDB79D39170CD7BD39977D67CD38E6DCB7DD37C5CB97FD37253B080D38665C382D37F5FBC83D2593C9885D352359186D35C3E9987D36A4CA8
89D35336908AD3593B968CD360439D8DD26548A28ED35E419B90D35D409992D35C3F9892D35C3F9894D27052AC96D37A5CB597D2795AB498D37153AC
9AD38465BE9BD38263BC9DD38162BA9ED38061BAA0D37052AAA1D27C5DB5A3D363469CA4D37659AEA5D3AB90D4A7D36E51A6A8D28E70C3AAD3795CB1
ABD2785BB0ACD3AF95D5AED3A78CD0AFD3AB91D2B0D2A78CD0B2D3775AADB3D39D83C8B5D39F84CAB6D3B39BD3B8D3A78ECCB9D38C6FBEBAD38265B5
BCD3A890CBBED39B82C4BFD3997FC2C0D3A891C9C2D3A891C8C3D3A089C4C4D39C83C1C6D39E86C0C8D3967EBBC9D3967FBBCAD3927AB8CCD38C73B4
CDD37259A0CFD3927BB5D0D39883B7D1D3917BB3D3D38E78B0D4D38670ABD5D28068A7D7D38873A9D9D38A76A8DAD3836FA4DBD379639DDDD38674A1
DED27B679AE0D339285DE1D338285CE2D3433266E4D3423165E5D23B2B5EE7D33B2B5DE8D2433365EAD3413062EBD33B2B5CEDD23E2E5EEDD23E2E5E
F0D3403060F1D2453565F2D3423262F3D34B3B6AF5D34A3969F6D34B3B6AF8D351416FF9D3594A74FBD35C4D74FCD2615476FDD3605375FFD35B4C72
00D48B6EC302D4866ABE03D58165B904D48165B906D47A5EB207D58165B908D58064B80AD47F64B80CD4886BC00DD48D70C40ED4876BC010D58468BD
11D48468BC12D48266BA14D47A5EB216D47156AA17D57459AD19D47A5FB319D57F63B71BD48569BD1DD49C7ED31ED4A688DB1FD4B296E220D5C5ACEB
22D4886AC324D49676D125D49171CD26D48C6DC728D4C2A5ED29D4B89AE92BD4BEA0EC2CD5BB9CEB2DD4AF90E52FD59473CF30D4B292E832D4AD8CE6
34D4B08FE735D5B697EA36D4CDB0F638D4C6A8F339D4CAACF43BD49B7AD73CD48968C83ED49472D33ED49472D340D48B69CA41D5B898EC43D4BA9AED
44D5CBAEF646D4C7A9F447D4CAACF549D4A684E04AD47252B24CD59977D84DD58261C24ED57E5DBD50D4A887E251D48261C252D58160C054D57454B4
55D48A68C957D4C5A6F258D4BFA0EF59D4BC9CEE5BD58B69CA5DD49572D35ED49976D860D47F5EBE61D48160C162D48564C463D48665C565D47D5DBD
66D48968C768D4A785E26AD4C8ABF26BD4C7A9F16CD5CEB2F46DD4C6A8F06FD4C6A9F070D4C3A6EF72D4B899E974D4906ECD75D59573D276D49775D4
78D4AA89E179D48F6ECC7AD48362C07CD49977D57DD48766C47FD57657B480D47B5BB882D47455B183D46A4BA785D46345A086D46648A387D57556B2
88D46D4FAA8AD47556B28BD4573A958DD462459F8FD45C3E9890D450348D91D4573A9492D46547A194D47455AF96D47657B097D562459D99D46E50A9
99D46E50A99CD5795BB39DD46D4FA79FD58A6BC3A0D47B5DB5A1D46E51A8A3D48264B9A4D48A6CC0A5D46E51A6A6D47B5DB3A8D47154A9A9D47559AC
ABD4BCA3DCACD4BBA3DBAED4AA90D2B0D48A6CBFB0D48A6CBFB2D4A288CBB4D4AD94D1B5D4A68CCDB7D4AC93CFB8D5AA91CEB9D59175C1BBD49478C1
BCD4A68ECABDD4AA93CBBFD49E85C4C0D4A48CC7C2D49D84C2C3D4A790C7C5D4846AB2C6D5A08AC2C7D4A28BC2C9D5937BB9CAD48C73B5CBD58C74B4
CDD4927BB6CFD4917BB4D0D49079B3D2D58B74AFD3D48A74AED4D48771ABD5D48F7AAED7D5826CA5D9D58571A4DAD4826DA2DBD5816E9FDCD48774A1
DED548366DE0D43E2D62E1D436265AE3D4433266E4D4433266E5D4423165E7D43C2C5EE9D43D2D5FEAD4433365EBD4423163ECD43C2C5DEED53B2B5D
F0D43E2E5EF1D4413161F3D4413261F3D53F2F5FF5D4503F6FF6D54A3A6AF8D44C3C6BF9D44F3F6DFBD5524270FCD45A4B74FDD45D4E74FFD4625476
00D68569BD02D67C61B503D67A5FB304D6775CAF05D67C60B407D58165B908D68468BC0AD5866ABE0BD58B6EC30CD68367BC0ED68569BD10D68367BB
11D67C60B412D6755AAE14D66E54A715D57055A917D57459AD18D68064B91AD69376CB1BD59073C81CD59B7ED31ED6B99EE520D5C5ACEB20D6C6ADEC
23D6AB8DDF23D6AB8DDF25D69B7BD527D58A6BC528D5A080DA2AD6B597E82AD5C7ABF02CD6C0A3ED2DD6C1A4EE2FD6C1A5ED31D6B090E532D5B393E8
33D6B191E635D6BD9EEE36D6B697EA37D6C2A4F039D6C6A9F23AD6CBAEF53CD6CFB3F73DD6D0B4F83FD6BFA0EF40D6C9ABF441D6C6A8F343D5C7A9F4
44D5CBAEF645D6C3A4F147D6BFA0F049D6B08FE84AD6B392EA4CD6B291E84DD68D6CCC4ED57E5DBD50D6B899EB51D68B69CA53D67B5ABB54D57454B4
55D59371D157D6C0A1F059D5A886E35AD67D5CBC5BD58B69CA5DD67857B85ED68664C560D68664C561D58261C262D57958B864D67A5AB965D67959B8
67D67C5BBB68D67F5EBE69D67E5DBD6BD69876D56CD6A786E06ED6BA9BEA6FD6B191E671D59F7DDB72D6A07DDD73D6A482DE75D69674D276D5A280DC
78D69E7CDB79D69F7DDB7BD69B79D77CD69775D37DD58C6BC97FD57657B480D67556B382D67354B183D67F5FBC85D58666C386D68868C487D57556B2
88D67959B58AD68464C08CD552358F8DD65337918FD66749A390D55F419B91D55C3F9893D65E419A95D655389196D654389097D66548A098D560439B
9AD66E50A89BD67557B09DD68263BB9ED67557AFA0D58869C1A1D663469DA3D55E4298A4D66E51A7A5D67E60B6A7D57356ACA8D6AB8FD4AAD6AF94D6
ABD5B096D6ACD6AD93D4AED5A68BD0AFD6785BAEB1D69E83CBB2D6A88ECFB4D6B7A0D6B5D6A389CCB6D6A88ECDB8D6A78DCCB9D6987CC4BBD58C70BE
BCD59D84C5BED6977CC1BFD69D84C4C0D69B82C2C2D6A28AC5C3D68E74BAC5D58D73B8C6D5A08AC2C8D6937BBAC9D69179B8CAD68E75B6CCD69179B6
CDD68D75B3CFD5866EAFD0D68E77B1D1D68770ADD3D68A74ADD4D68A74ACD5D68671A9D7D68F7BABD9D58571A4DAD67E6A9FDBD6614C89DDD55E4985
DFD6412F65E0D6402F65E1D6433267E3D637275BE4D636265AE5D63F2E62E7D6433266E8D53B2B5EE9D63B2B5EEBD63A2A5CECD63D2D5FEED63F2F61
F0D53C2C5DF1D63B2B5CF2D63E2E5FF4D6403060F5D63F2F5FF6D6423262F8D64F3E6EF9D64B3B6AFBD64C3C6BFCD55C4D75FED65B4B74FFD65B4C74
00D78165B901D77B60B303D88165B904D77F64B805D78064B807D78468BC09D78D70C50AD7876BBF0BD78266BA0DD78468BC0ED78367BB10D7795DB1
11D7755AAE12D77459AD14D76D53A615D7775BAF17D78266BA18D78C6FC41AD7A184D81BD7AA8DDE1CD7B195E11ED7C5ACEB1FD8C0A6E921D7C0A6E9
22D7C9B1EE23D79D80D225D78163BC27D7AE90E228D79F7FD92AD7A382DD2BD7BB9DEA2CD7BFA2EC2ED7C5A9F02FD7C5A9F030D7C7AAF132D7A382DE
34D8A685DF35D7B999EB36D7C9ACF338D7BB9CED39D7C9ACF43BD7C7AAF33CD7C5A7F23DD7C9ABF43FD7CEB1F740D7C0A1F041D7C0A1F043D7B898EC
44D7CDB0F746D7CCAFF647D7C6A8F349D7CEB1F74AD7BA9BEC4CD78C6BCC4DD7A280DD4ED7C2A4F14FD7C5A7F251D77C5BBC53D76344A354D77858B6
55D7BD9DEE57D7B898EC59D77E5EBE5AD7805FC05BD76546A55CD75A3B9A5ED77050B05FD77A59B961D77958B862D77757B764D78160C065D77C5BBB
66D77F5EBE68D78563C369D78060BF6BD77B5BBA6DD78867C66ED7A382DE6FD7A280DD70D79D7BD972D79D7BDA73D79F7DDB75D79E7CD976D79D7BDA
78D7A382DD79D7906FCD7AD78968C67CD77B5BB87DD78463C17FD78362C080D77555B282D76A4BA783D77657B384D77E5EBB86D77D5DB988D77C5DB9
89D77354B08AD78666C28BD76E4FAA8DD75538928FD761449E90D76A4CA692D77052AC93D762459E94D7563A9396D77254AD97D77556AF99D77A5BB4
9AD76A4CA59BD764479F9DD77D5EB79ED77254AC9FD77355ACA1D77557AEA2D8B69BDCA4D7A68AD2A6D7AF94D7A7D7BAA1DCA8D7A98ED4A9D7BCA4DD
ABD7A084CEADD7A489CEAED78265B7B0D7A68CCFB0D7A68CCFB2D7B79FD6B4D7A78ECEB5D7A288CBB7D7A288CAB8D7A187C9B9D79074C0BBD79E84C6
BCD7A48CC9BDD7997FC3BFD7A38BC7C0D79B81C2C2D78F75BBC3D7967DBEC5D79981BEC6D7866BB3C7D79F89C0C9D89D86BDCAD79C86BDCCD78D75B4
CDD7947DB6CFD7917AB3D0D88770AED1D88A73AED3D78972ACD4D78670AAD6D77E68A4D7D7816CA4D9D77D689FDAD7604B88DBD7523E7ADDD748366C
DED749376EE0D7413065E1D7402F65E3D7413065E4D737275BE5D736265AE7D7423165E8D7433266EAD73C2B5EEBD73C2C5EECD73A2A5DEED7443466
EFD7413163F1D73B2B5CF2D83B2B5CF3D73D2E5EF5D7413161F7D7403160F8D7473767F9D74A3A69FAD7483867FCD84A3A69FED7544471FFD75D4F76
00D87B5FB301D97E62B602D87A5FB304D98468BC06D8866ABF07D88B6EC309D88468BC0AD98569BD0BD88367BB0DD97F63B80ED88266BA10D97055A9
11D87156AA13D86F55A814D97F64B816D98D71C516D98D71C518D9A486DA1AD9B499E31BD8B397E21CD9C6ADEC1ED9C0A6E920D8C1A7E921D9C3A9EA
22D9A486DA24D8A284D925D9A88ADD27D97F61BA28D99374CE2AD99B7BD62BD9A181DB2CD8B596E72ED8C6A9F02FD8C2A5EE31D9BB9DEB32D9C5A8F0
33D8BFA1EE35D8C1A3EF36D9BD9EED38D9C9ACF339D9B99AEC3AD9B08FE73CD9BFA1EF3DD9C8AAF33FD8C6A8F340D9B99AEC42D8BE9FEF43D8C6A8F3
45D9C9ACF446D9C9ACF448D8BE9FEF48D8BE9FEF4AD89674D54BD9B898EC4DD99371D24FD99270D150D97E5EBE52D97353B352D87D5CBD54D98D6CCA
55D9BA9AED56D8B898EC59D8A07EDC59D8A07EDC5BD95D3E9D5DD94B2E8C5ED85B3D9C5FD86E4EAE61D96C4CAC63D957399864D86C4CAB65D87151B0
67D96D4EAD68D86F4FAE69D96849A86BD97E5DBC6CD98160BF6ED97050AF6FD97555B471D97050AF72D8916FCF73D89D7ADA75D97E5EBC76D89876D5
78D89472D17AD87A5AB87AD87A5AB87CD87455B27DD87858B67FD87253AF80D86E4FAC82D88060BD83D87A5AB784D97D5DB986D9B092E087D99B7BD4
89D8795AB58AD87253AE8CD84D308A8DD84B2F888FD84F338C90D8583B9492D95E409A93D84D318A94D97456AF95D98465BE97D87153AC98D88263BC
9AD89B7CCF9CD99273CA9DD87355AD9ED87254ACA0D88669BCA1D9C0A7E1A2D9B59ADBA3D9B89EDDA5D9BFA7E0A7D8BEA6DEA8D8BBA2DCAAD97A5DAF
ABD89A7EC9ACD8896BBDAED9AA90D2B0D9B199D4B1D9B59DD6B2D8B9A2D8B4D9B59ED5B5D9B9A2D6B6D8B39CD3B8D8A288C9B9D9A38AC9BBD8A48BC9
BCD8A78FCABDD9B099CEBFD9A48DC7C1D99880BEC2D9856AB5C3D89A81C0C5D89077BAC6D98066AEC8D99981BCC9D98C74B5CAD89077B6CCD99882B9
CED89680B6CED9876EAFD0D98871AED1D88A73AED3D88F7AAFD4D97B64A4D5D87B64A3D7D97F6BA1D9D8523E7ADAD94C3973DCD84D3B72DDD94E3B73
DED848366DE0D948366DE1D948366DE3D93F2E63E4D9423066E6D93A295EE7D936265AE8D938275CEAD9433266EBD83D2D60EDD93C2B5EEED93D2D60
EFD8433265F0D9402F62F2D93D2D5FF3D83C2C5DF5D93B2B5CF6D93E2E5FF8D9403060F9D8433363FBD8503F6FFCD84A3A69FDD9493968FFD8503F6D
00DA8165B901DA8064B803DA8569BD05DA8D70C506DA876BBF07DA8266BA09DA8468BD0ADA8367BC0CDA7A5EB30CDA7A5EB30EDA7459AD10DA6F54A8
11DA7459AD12DA7C60B414DA876BBF16DA9C7ED317DAA587DB18DAB094E119DAB599E31BDAC5ACEC1CDAC5ACEB1EDAC3A9EA1FDACAB2EE21DAA386D9
23DA9C7ED324DA9477CC25DA9476CC26DAAD91DE28DA7C5FB72ADA9172CC2ADA9172CC2CDAB698E72EDAC4A8EF2FDAC2A5EE30DAB89AE932DAC7ABF1
33DACFB4F534DAB494E836DAB393E738DAB898EA39DAB494E93ADABA9BEC3CDABFA1EF3EDABFA0EF3FDABA9BED40DABD9EEE41DAB797EB43DABD9EEE
44DABFA0EF46DAD6BAFB47DAD1B4F849DA9D7CD74ADAB493EA4CDA8766C54DDA6F50AF4EDA7858B850DA7D5CBC51DA6E4EAE52DA8362C354DA7657B3
55DAC7A9F357DACEB1F659DA8867C75ADA6142A25BDA5335945DDA5637965EDA5638975FDA55379661DA7555B563DA482B8964DA593B9965DA5C3E9C
67DA6546A568DA6B4CAA6ADA6E4EAD6BDA6F4FAE6CDA6A4BA96EDA7454B36FDA7656B570DA6A4BA972DA6748A673DA6A4BA975DA7F5EBC76DA7C5CBA
77DA7A5AB879DA8F6ECC7ADA8A69C77CDA6F50AD7DDA6D4EAB7EDA6546A380DA4A2D8982DA573A9583DA60429D84DA6547A385DA7959B587DA9575CD
88DAB69AE28ADA7D5DB98BDA7859B48DDA6D4FA98EDA60429C90DA6447A091DA61449D93DA7153AD94DA8061BB96DA7E5FB897DAA689D699DA7E60B8
9ADA7E5FB89CDAAB8ED89CDAAB8ED89EDAA98CD7A0DAA98CD6A1DAA88BD5A2DAA487D3A4DAB095D8A5DAB298D9A7DAB096D7A8DAAB90D2AADA9D81CC
ABDAA88DD2ADDAAB91D2AEDAAD93D3AFDAB49CD6B0DAB198D4B2DAC0A9DBB3DAB69FD6B5DAB59DD4B6DABAA3D6B7DAB199D1B9DAB9A4D4BBDAB7A1D2
BCDAAF98CEBEDAA28AC6BFDAA18AC4C0DA7056A1C1DA6C519EC3DA5D4490C5DA856AB3C6DA9279B9C7DA9078B8C9DA9780BACADA957EB8CBDA947DB7
CDDA8871B0CFDA9681B5D0DA917CB2D2DA8670ABD3DA8670AAD4DA806AA5D6DA735C9BD7DA533E7DD8DA4D3976DADA4F3C75DBDA4C3972DDDA4F3C74
DEDA4E3C73E0DA47356CE1DA48366CE2DA48366DE4DA3E2D63E5DA413066E7DA3B2B5FE9DA37275BEADA423166EBDA433266EDDA413064EEDA3B2B5E
EFDA3C2B5EF1DA3D2D5FF2DA443365F3DA403062F5DA3B2B5CF6DA3B2B5CF8DA3E2E5EF9DA413161FBDA403060FCDA463565FEDA493968FFDA493968
00DB7F63B701DB8468BC03DB8B6EC305DB8468BC06DB8468BC07DB8367BB08DB8468BC0ADC775BAF0BDC765BAF0DDB7459AD0EDB6E54A70FDB6E53A7
11DB7E62B612DC8B6EC314DB9174C915DCAC90DF17DBB296E218DBB599E319DBC0A6E91BDBC1A8EA1CDCC4ABEB1EDCBDA3E81FDBBFA5E821DC9B7ED3
23DB9477CC24DB9376CB25DB8C6FC427DBB79DE228DB9779CF29DC9073C92ADC9B7CD42CDC9E7ED92EDBAF90E42FDCB293E630DBBDA0EB32DBB495E8
34DCC0A3EE34DCC0A3EE36DCB697E938DBB899EA39DBAD8CE53ADCB190E73CDCB595E93DDCB08FE73FDCC0A1EF40DBC3A5F141DBC1A2F043DCBE9FEE
44DCC0A2EF46DBC0A1F047DBC4A6F249DBC4A6F14ADBC0A2F04CDB8F6DCE4DDB7555B54FDB6748A750DB694AA951DB694AA952DB7858B854DB8768C2
56DBBA9AEC57DBB899EB59DC6B4CAB59DB694AA95BDB5739975DDB6546A55EDC6C4CAC5FDC7555B461DB6A4AA962DB4B2E8C63DB4C2E8C65DC5F419F
67DC6243A268DB6A4BAA6ADC6647A56BDB7454B36CDB6445A46DDB6445A36FDC6A4BA971DB6647A572DB6A4BA974DC6647A575DB6E4FAC76DB7152AF
78DB60429F79DB6243A07BDB7859B67CDC6244A07EDB5F419D7FDB52359180DB51349082DB50338F83DB583B9684DB62449F86DB8565C187DB7859B5
89DBBDA2E38ADBB093DC8BDC6648A28DDBA588D48FDC9574CF90DB7E5FB991DB9574CF93DC9374C994DB8565BF95DBA486D497DC7052AB98DB8363BD
9ADB8C6DC59BDBA284D39CDBAB8ED89EDBB196DBA0DBA284D3A1DC9F81D1A2DCA487D3A4DCB89EDCA6DBA083CFA7DB8C6EC0A8DCAD93D5AADCBEA6DD
ABDBBCA4DBACDBBAA2DAAEDBBBA3DAAFDBB39AD5B1DCC1ABDCB2DCC5AFDDB3DBBFA9DAB5DBBCA6D7B7DCB199D1B8DBBBA5D5B9DBAD96CEBADBA991CC
BCDC6C51A0BEDB8A70B5BEDB8A70B5C0DB664B99C2DC6C539DC3DB5F4691C4DC957CBCC6DC8E75B7C7DB9077B8C9DB9982BBCADC9E89BDCCDC8E76B3
CDDB927BB4CFDC8A73AED0DC8C76AFD1DB8A74ADD3DC806BA3D4DC624D8BD6DB574380D7DB4C3875D9DB4D3A74DADB4D3A73DCDB4C3972DDDB513E76
DEDC513E76E0DB4A386FE1DC4A386FE2DC46346BE4DB433268E5DC443268E6DB413065E8DB3E2D62EADC37265BEBDB402F63ECDB423165EEDB433266
F0DB3C2C5EF1DB3A2A5DF2DC3E2D60F4DB423163F5DC423264F6DB3B2B5CF8DC3C2C5DF9DB3E2E5EFBDB3F2F60FCDB3F305FFEDC423261FFDB4F3F6E
00DD8A6EC202DD876BBF03DD8266BA04DD8468BC06DC8468BD07DD8367BB09DD765BAE0ADD7459AD0CDD6D53A60DDD7156AA0EDD7A5FB30FDC785CB0
12DD9D7FD413DDA183D814DDAC8FDF15DDB195E117DDC5ACEB18DDC3AAEA1ADDC2A9EA1BDCC2A8EA1CDDC2A9EA1EDDA285D920DC9F81D720DD9B7ED3
22DD9376CB24DD8266BA25DD8569BE26DD8E71C628DD9678CD29DDB89DE52ADD9779CF2CDC9E7ED92EDDCDB3F22FDDD2B8F530DDAC8DE232DCBB9DEA
34DD8C6CC935DD9575D136DD9979D338DDAA89E339DDAF8EE63ADDC6A9F13CDCB595E93DDDB99AEB3FDDB99AEC40DDB594E942DDBB9CED43DDBC9DED
44DCC0A2EF46DCCDB0F647DDB899EB49DDC4A6F14ADDC8AAF34CDDB292E94DDD7E5EBC4EDD6748A74FDD6041A051DD694AA952DC5A3C9B54DD9C7BD6
55DCCEB1F657DDC2A4F058DDBD9EEE5ADD6A4AAA5BDD6E4FAE5DDD7050AF5EDD5B3C9B5FDD55379561DC6041A063DC6647A664DD6243A165DD6647A5
67DD6042A068DD5E3F9D69DC6849A76BDD6042A06DDC6B4CAA6EDD6D4EAC6FDD7D5DBB71DD7B5BB972DD7C5CBA73DD6F4FAD75DD6647A576DD6B4CAA
78DD6749A679DD5B3D9A7ADD5235917CDD60429F7EDD6E4FAC7FDD7152AE80DC6C4DA982DD6446A283DD6648A485DD684AA586DD694BA688DD7657B2
89DD7B5CB78ADC6547A18CDD7E5FBA8DDD9B7BD38FDD9A79D290DDAD8FDC91DDA788D993DD9272CB94DD8566BF95DD7D5EB797DD8A6AC399DD9273CB
9ADDAD91D99BDDB094DB9DDDAA8DD89EDDA689D59FDDA689D5A1DDAF94D9A2DDB196D9A4DDB69DDBA5DDA68AD3A6DCAA8FD5A8DDBBA3DCAADDBBA3DB
ABDCBBA4DBADDDAA90D2AEDCA78CD0AFDCA88ED0B1DDB8A1D7B2DDBFA9DAB3DCCDB9E1B5DDC3AEDAB7DDAE97CFB8DDA58CCAB9DCA78ECABADD8569B8
BCDC6C51A0BDDC684E9CBFDD5B428FC0DD5E4591C2DDA089C1C3DD9880BEC4DD8F76B9C6DD957DBAC8DDA38EC0C9DDA08BBECADD9F8ABDCBDD917AB5
CDDD8D76B1CEDC8C75B0D0DD8D77AED2DD594285D3DD533E7FD4DD594383D5DD4B3775D7DD55417BD8DD4D3A74DADD422F68DBDD4E3B74DDDD503D76
DEDC513E76E0DD513E76E1DD4E3C73E2DD49376FE4DD46346BE5DD49376DE7DD3F2E64E8DD413066EADD402F64EBDD37275BECDD36265AEEDD423165
EFDD433266F1DD3D2D60F2DD3C2B5EF3DD3E2D60F5DD3F2F61F6DD433365F7DD3F2E60FADD3B2B5CFBDC3F2F5FFCDD3E2E5EFEDD3F2F5FFFDD403060
00DE8B6EC302DE8468BC03DE8367BB04DE8468BC05DE8266BB07DF765AAE09DE7459AD0ADE6E54A70BDE6F54A80DDE7B5FB30EDE7F64B810DE8D70C5
11DEA082D713DEAA8DDE14DEB194E116DEC5ACEC17DEC4ABEB18DFC0A6E91ADEC4ABEB1BDEBFA5E91CDEBBA0E61EDE9E80D620DE9476CC20DE9476CC
22DE8C6FC423DE8266BA25DE8F72C726DE9679CE27DE9578CD29DFC5ABEB2BDEB093E12CDEB295E42EDEA586DC2FDFBEA1EA30DECCB2F232DEBB9DEA
34DEA888E034DFB89AE936DE8C6CC938DE8C6CC839DEBA9CE93ADEAC8BE43CDEC8ABF23DDEBE9FED3FDEBA9BEC40DEBC9EED41DEC2A4F043DEBA9BEC
45DEB595EA46DFB99AEB47DEBFA1EF49DEC7AAF34ADEB392E94BDEB292E84DDFA180DC4EDE7656B550DF6546A551DE6C4CAB53DE7B5BBB54DE8A69C8
56DFA280DC57DEAD8CE359DE6243A25ADE694AA95BDF6F4FAE5CDF5B3C9B5EDE5C3E9C60DE5D3F9D61DE6B4CAB62DE6647A663DE6748A665DE5D3F9D
67DE57399768DE6042A069DE5638966BDF5F419F6CDE694AA86EDE6E4EAC6FDF6849A771DF694AA872DE7656B473DE7253B075DF5A3C9977DE7555B3
78DF5B3D9979DF4F328E7ADE573A967CDE7152AE7DDF6547A37FDF7858B580DE6B4DA981DE7353B083DF8060BD85DE6648A386DE6A4CA787DE6C4DA9
88DE6C4EA98ADF7556B18BDE8D6EC78DDFBA9EE48FDEB497E090DEAC8EDC91DFA587D993DFC4AAE794DE9D7DD495DE9D7DD397DE9070C998DFAB8ED9
9ADEB69BDE9BDEBFA6E39CDFB297DC9EDEA689D5A0DEAC90D7A1DEB297DAA2DFB297DAA4DFB89FDCA5DEB196D8A7DEBBA3DCA8DEBEA7DEAADEAB91D3
ABDEAD93D4ACDEB59CD7AEDEB59DD7B0DEC5AFDEB1DFAB92D0B2DFB59DD5B3DEBEA8D9B5DFA88FCDB7DE8F73C0B8DE886BBBB9DF957AC1BBDE8064B2
BCDF9C82C3BDDE755BA7BFDE8368B2C1DE9980BFC1DE9980BFC3DE9A82BFC5DE9D86BFC6DE9D86BEC8DE9983BBC9DE9B85BBCADE937DB7CCDE8D77B2
CDDE8A73AFCEDE8B74AFD0DE70599BD1DE543E80D3DF543F7ED4DE55407FD6DE604B86D7DE5B4782D9DE4E3B74DADF4E3B75DCDE4F3C75DDDE4D3A73
DEDE503D76DFDF503D76E1DE513E76E2DE4E3C73E4DE47356CE5DE46346BE7DE45346AE8DF46346BE9DF402F65EBDE413065EDDF38285CEEDE3A295D
EFDE433266F1DE423165F2DE3F2F62F4DE3C2C5EF5DE3A2A5DF7DE443466F8DE413162FADF3C2C5EFBDE3C2C5DFCDF3C2C5DFEDE403060FFDE3F3060
00E08468BC01E08569BD03E08367BB04E08064B806E0765BAF07E07156AA09DF6E54A70AE0765BAF0BE07E62B60DE0896CC10EDF8669BE0FDF8D71C5
11E0AD91E013E0BA9FE614E0C5ACEB15E0C5ACEB17E0BEA4E818E0C6ADEC19DFC5ACEC1BE09F81D61CE09F81D61EE09376CB1FE09376CB20DF9376CB
22E08569BD23E08F72C725DF9477CC26DF9477CC28E0C7AEED2AE0C1A7EA2BE0C1A7E92CE0BDA2E82DE0A788DD2FE0C5AAED30E0C2A6EC32E0BC9FEA
34DFB89AE935DFA180DB36E0AA8AE137E09C7CD739E09A79D73BE09C7BD93CE0B495E83EE0CEB3F53FE0BB9CEC40E0C9ACF341E0C1A3EF43E0B696EA
44E0B99AEB46E0CEB2F647E0DAC0FC49DFBC9DED4ADF9D7BDA4BDFBC9EEC4DE06F4FAE4EDF7555B450DF6546A551E06244A253DF7050AF54DF9D7CD9
55E0CDB0F557E08160C058E0694AA95ADF6A4AA95BE06949A85CDF5B3C9B5EE0492C8A5FDF4F329061DF7253B262E07454B364E057399665E05A3C9A
66E051339168DF583A9869DF5537956BDF5F419F6DE05436936EE05E409E6FE06A4BA970E06B4CAA72DF684AA773DF5B3E9A75E052359176E0553894
78E053369279E04F328E7BE06748A57CE06F50AC7DE06B4CA87FE07657B380E0795AB681E07051AD83DF8060BD85E09271CC86DF8464C087DF7455B0
88DF7758B38AE0A788DA8CDFC1A5E78DE0A383D88FE09B7AD390DFA485D891DFA587D993E0C6ACE894E0C8AFE996E0AD90DB97DF9D7ED299E0CEB7EA
9AE0C6ADE69CE0AE92DA9CE0AE92DA9EE0BFA6E19FE0B59ADCA1E0A88CD5A3DFB49ADAA4E0B298D9A5DFB9A0DCA6DFB89FDBA9DFA78CD1AAE0A488CF
ABE0A58AD0ACE0B39AD6AEE0B9A1D8AFE0BAA2D8B0DFAF96D3B2E0BCA5D8B3E0B39CD3B5DFA88FCDB6E07559AAB8E0987DC3B9E0A58CC9BBE0A088C6
BCE0AD97CCBDE0A48DC7BFE09379BDC0DF9E86C2C2DF9E86C0C3E09B83BFC4DF9E87C0C6E09078B7C7E0A08ABEC9E09984BACADF9983B9CCE08F79B2
CDE0755DA1CFDF574084D0DF4F397CD1E0533D7ED2DF4F3A7BD4DF5B4682D6E05A4682D7E05D4884D9DF523F79DAE0513E78DBE04E3B75DDE0423069
DEE04F3C75E0DF4C3972E1DF513E76E2E0513E76E4E04E3B73E6E048366DE7E045346AE8E049376EEAE0412F65EBE0402F65ECE0423166EEE03A295E
EFE036265AF1DF433266F2E0433266F4DF3B2B5EF5E03B2B5EF6E03C2C5EF8E03C2C5EF9E0423264FBE03D2D5EFDDF3B2C5CFEE03B2B5CFFDF3F2F5F
00E18468BC01E18367BB03E17B5FB305E17459AD06E17055A907E16D53A609E28064B80AE17E63B70CE18A6DC20DE19174C90EE19C7ED30FE1A688DB
11E1B599E312E1BBA0E614E1C1A7EA16E1BFA5E817E1C7AEEC19E1BA9FE619E1BA9FE61BE29B7DD21CE19B7DD21EE19376CB1FE18C6FC420E18266BA
22E19073C823E19275CA25E19E81D526E1BCA1E728E1C1A7E929E1C1A7EA2BE1BFA5E92CE1BFA5E92DE1BDA2E82FE1BCA1E931E1BDA1EA32E1C5AAEE
33E1B395E535E1BA9DE936E1AF90E437E1B293E639E1AE8EE43AE19070CD3BE18666C33EE1B495E83FE1A785E140E1A483DF42E1BA9BEB43E1BA9BEB
44E1B494E846E1D2B6F747E1C7AAF249E1D2B7F84AE1BA9BEC4CE17C5CBB4DE16849A84FE17757B64FE17757B651E16E4EAD52E17555B454E1CCB0F5
55E1B393E957E18867C658E17757B65AE15A3C9A5CE14F318F5CE14F318F5EE1472B8860E15C3E9C60E26748A762E16B4CAA63E160419F65E16A4BAA
66E17252B168E15B3D9B6AE15436936BE15033906CE150328F6EE16648A56FE16849A771E16345A272E1583A9773E14A2D8A75E1472B8676E14C2F8B
77E1593B9779E151348F7AE15D3F9B7CE16C4DA97DE16446A27EE16E4FAB81E18161BD82E18060BC83E18060BB84E1BA9EE486E1BB9EE687E1AF91DE
89E1AB8DDC8AE1B092DF8BE1AF91DE8DE1AA8CDB8EE1B092DE90E19F80D591E1B89CE193E1B69AE094E1B69AE096E1C0A6E497E1D4BDEE98E1D3BCED
9AE1BAA0E09CE1BDA3E19DE1B69CDD9EE1B89DDDA0E2AC90D7A1E1A88CD5A2E19E80CFA4E1AF94D7A5E1B298D8A6E1B197D7A8E1A68BD1AAE1C0A9DD
ABE1BAA2DAACE1BCA5DAAEE1BBA3D9AFE1C4AEDDB1E1A98FCFB2E1A990CDB3E18B6FBDB5E16B50A0B7E19C83C5B8E19479C1B9E1987EC3BAE1A088C6
BCE1957BC0BEE19379BEBFE1957CBEC1E19F87C1C2E1A18AC2C3E1977FBCC5E1947CB9C6E19D86BDC7E19680B9C9E18A72B2CAE18C74B2CBE1927CB4
CEE1523C7FCFE1594385D0E1533E7FD2E15B4784D3E15D4885D4E15B4783D6E1594581D7E15C4883D8E15C4884DAE15E4A85DBE1503D77DDE1423069
DEE1433069E0E14D3B73E1E1503D76E3E1513E76E4E1513E76E5E14E3B73E7E148366DE9E14A386EEAE147356CEBE1413065ECE1402F64EEE1433167
F0E136265AF0E136265AF2E13F2F63F3E1423165F5E1433265F6E13D2C5FF8E13E2D60FAE13F2F61FBE1433365FCE1403061FDE13B2B5CFFE13B2B5C
00E38165BA02E2795DB103E27559AD04E27459AD05E36E53A707E37B5FB309E28064B80AE38C6FC40BE28C6FC40DE29D7FD40EE3B296E210E2B599E3
11E3C6ADEC12E2C7AEEC14E2C0A7E916E3C2A8EA16E3C2A8EA18E39D7FD41AE29E81D61BE29B7DD21DE38C70C51EE38266BA1FE28266BA21E39174C9
22E39477CC24E29A7DD125E3C0A6E926E2C2A8EA28E3C0A6E92AE3BDA2E82BE3C0A6E92CE2BFA5E92DE2BA9FE62FE2AE90E131E2C6ACEE32E3C8ADEE
33E3BDA1E935E2B99BE836E2BEA1EB38E38D6EC839E2C1A5ED3BE3BA9CEA3CE39776D33DE2A989E13FE2A17FDB40E38B6AC842E2C7AAF243E2B696E9
45E3A381DD46E2BD9FED47E3BFA1ED48E3C0A1EE4AE2B898EA4CE2593B994CE34F328F4EE26F50AE50E27555B451E38C6ACA53E2C2A5EF54E38363C2
56E39775D357E28968C758E37858B75AE35B3D9B5BE2593B995CE2492D8A5EE24D308E5FE37C5BBA61E37252B162E26E4FAD63E38666C565E37252B1
67E26F50AE68E3694AA869E27050AF6BE25E409D6CE26A4BA96EE25739966FE35F419E70E25D3F9C72E24E318E73E355389475E3593B9876E24F328E
78E36C4DAA79E25537937BE35F419D7CE25E409C7DE3694BA77FE27C5CB980E37A5AB782E3A889DC83E2AE8FDF84E2BB9FE686E2AF91E087E3B295E1
89E2AB8DDD8AE3BA9DE48CE2B497E18DE2AC8EDD8EE2B79BE290E3B498E091E3A789D993E2A789D894E3C9B0E996E2D5BEEE97E3C7AEE798E3B599DE
9AE2B397DC9CE3B297DB9DE2B398DB9EE2AA8ED7A0E3BBA2DEA1E3B196D9A2E3BDA4DEA4E3C1A9E0A5E2AC91D5A6E3C4ADE1A8E3BAA1DBA9E2BFA7DD
ABE3BBA3DAACE3BBA4DAAEE2BDA6DAAFE37F63B4B1E28366B7B2E3AE96D1B3E29073C1B5E29378C1B6E3AE97CFB8E2AA92CCB9E39C83C4BBE3997FC1
BCE2987FC1BEE39B83C1BFE39278BCC0E29B83C0C2E3AA95C6C3E3A48FC2C4E29B85BEC6E2927AB7C8E27F67AAC9E28B73B1CAE26F569CCCE2654E93
CDE3432E70CEE2513C7ED0E3594582D2E25E4A87D3E25B4683D4E25C4884D6E35B4783D7E2594581D8E25B4783DAE2604C87DCE24F3C76DDE34F3C76
DEE34E3B75DFE345326CE1E34F3C76E3E24C3971E4E34C3971E5E3513E76E7E34E3B73E8E248356DE9E347356CEBE349376EECE348366DEEE33E2D63
EFE3413065F1E33F2E63F2E337265BF4E33C2B60F5E3433266F6E3433266F8E3402F62FAE33C2B5EFAE33C2B5EFCE33D2C5FFEE23C2C5DFFE33D2D5E
00E47459AD02E47156AA03E46D53A604E46D53A606E47D61B607E47F63B708E48569BD0AE4A183D80BE4A284D90DE4B195E20EE4B69BE410E4C5ACEB
11E4C5ACEC13E4C0A6E914E4C8B0ED16E4B398E317E49D7FD518E49F81D71AE49376CB1BE49376CB1DE48165BA1EE48468BD20E49275CA21E49477CC
22E49B7ED223E4B79BE425E4C2A8EA27E4BFA5E928E4C0A6E929E4BCA2E72BE4BFA5E92CE4B499E32DE4B69BE42FE4C3AAEB30E4BCA1E732E4C0A5EA
33E4BA9DE734E4BB9FE836E4C1A5EC38E4BDA1EA39E4A686DF3BE4A180DC3CE48E6ECB3DE49877D43FE4B090E540E4B899E942E48263C043E46648A5
45E4684AA746E46E4FAC47E46748A649E45639964AE45639964BE4694AA84DE46A4BA94FE46A4BA950E48767C551E49775D552E49573D354E4B696E9
56E48161C057E47B5BBA59E46E4FAD5AE46547A55BE46D4DAC5DE47555B45EE47E5EBC60E47959B861E48B6AC962E49573D364E4906ECE65E48766C5
67E48463C268E47253B169E4694AA86BE47152B06CE47454B26EE47152B06FE47959B771E47757B572E47D5DBA73E47353B074E47556B376E47455B2
78E47152AF7AE45F419D7BE4593B977CE46547A37DE46C4EAA7FE46648A380E47859B582E49271CD83E47F5FBB85E4B294E186E4BDA1E687E4BEA2E7
89E4C4A9E98AE4BEA2E68BE4B99CE38DE4BEA3E58FE4C3A9E790E4B69AE092E4B69AE093E4D1BAED94E4CFB7EC95E4C2A8E597E4B599DE99E4A78AD7
9AE4AF93DA9BE4B79CDE9CE4B69CDD9EE4B095D99FE4A589D4A1E4C8B1E4A2E4CFB9E7A3E4C5ADE2A5E4B9A1DBA6E4B89FDAA8E4B298D6AAE4A88ED1
ABE4A68BCFADE4A186CCAEE48669BAAFE49276C3B1E4B59ED5B2E4AB93CFB4E49E84C7B5E4A48BCAB6E4AD96CEB7E4A991CBB9E49A81C3BAE4967CC1
BCE4B6A1CFBEE4A791C7BFE4AA95C8C1E4A690C4C1E4A690C4C3E4A38EC1C5E4836AAFC6E4765DA4C7E4735AA0C9E45F488ECAE4483277CCE4493476
CDE4604A8CCFE4644E8DD0E4564280D2E45D4885D3E4624D8AD4E45E4986D6E45C4784D7E45C4784D8E45F4B87DAE45B4782DBE45C4883DDE45D4983
DEE44F3C76E0E444326BE1E443316AE2E4503D77E4E4503D76E6E4513E76E7E4534078E8E44E3B73EAE447356CEBE447356CEDE448376DEEE4433167
EFE43E2D63F1E4443368F2E4402F64F3E437275BF5E439295DF7E4433266F8E4433265F9E4423165FBE43C2C5FFCE43C2C5EFEE4423164FFE4433264
00E57459AD02E56D53A603E56F54A805E68165B906E58064B807E5886CC108E58E71C60AE6AC8FDF0BE5AA8DDE0CE5B094E10EE6C3AAEB10E5C2A8EA
11E5C0A6E913E5C9B0ED14E5C4ABEB15E5B094E117E69C7ED318E59B7ED31AE68D70C51BE58D70C51DE58468BC1EE59275CA1FE59275CA21E6B79BE4
22E5B79BE423E5BBA0E725E6BEA4E826E5BEA4E828E6BEA4E829E5BEA4E82AE5BEA4E82CE5BA9FE62EE5BEA4E82FE6BBA1E731E5BCA1E732E5BA9FE6
33E5B69AE535E6B99DE737E5BDA1EA37E5BDA1EA39E5C0A3EC3AE6B99CE83CE59172CC3DE5785AB53FE5BEA1EC40E5AD8DE342E5AA8AE243E5A17FDC
45E57B5BB945E57B5BB947E5694BA849E55D409D4AE57455B24BE56D4EAC4DE67354B14EE67E5EBC50E6805FBE51E67D5DBB52E58968C754E5AC8CE3
55E68F6DCD57E58C6BCA58E67757B55AE55234925BE55B3D9A5DE67151AF5EE67051AF60E57050AF61E57757B562E67253B164E58B6AC965E58E6DCC
67E67757B568E56B4CA96AE57959B86BE58565C36DE67152AF6DE57758B570E57555B371E58363C072E67E5EBC73E67C5CB975E57253B076E56F50AD
78E57556B27AE56446A17AE6593C977CE57455B17DE67455B17FE67758B380E58666C282E56E50AB83E6A283D785E6BA9EE586E5C1A6E888E6B294E0
88E5BEA2E68BE5C6ACEA8CE6C8AFEA8DE5BA9EE38EE5B497E090E5C1A7E691E5CAB1EA93E6DCC6F294E6BCA1E295E5B195DC97E6AC8FD998E5A98CD8
9AE6A385D49BE5AC90D89DE5A487D39EE5A78BD5A0E5C2AAE1A1E5C3ABE1A3E5BAA1DCA3E5BAA1DCA5E5C9B3E3A7E5B298D7A8E5AA90D3A9E5AF95D4
ABE69477C6ACE58C6FBFAEE6A389CCAFE6A88FCFB1E5B6A0D5B2E6BEA9D8B3E5AC94CFB5E5AC94CDB6E6A48CC9B8E6A188C6B9E6A992CABBE6B5A0CF
BCE5B6A1CFBDE5B19DCCBFE5A58FC5C1E5A58FC3C2E59881BBC3E59079B5C4E6927BB7C6E68871B0C8E5866FAEC9E56C5599CAE5574084CCE5654F91
CDE665508FCFE5675190D0E5624D8BD1E556427FD3E55E4986D4E65E4987D6E65B4784D7E65F4A87D9E55F4A86DAE557437EDCE55C4883DDE65E4A85
DEE5594580DFE5503D77E1E545326CE3E643316AE4E54D3B73E5E5503D76E7E5513E76E8E5534079EAE54B3870EBE64B3970ECE547356CEEE548366D
EFE5433268F1E63F2E64F3E5413065F3E5413065F5E536265AF7E637275BF8E5433266FAE5433266FBE53C2B5EFCE53C2C5EFDE53D2D60FFE53F2F61
00E76E54A701E77459AC03E67A5EB204E78367BB06E6896DC107E79C7ED309E7AE91E00AE7B398E30BE7B99EE60DE7C4AAEB0FE7C1A7E910E7C3A9EA
11E6C2A8EA13E7AB8EDE14E79E80D615E79E81D617E79376CB18E79376CB1AE78165BA1BE78367BC1CE79073C91EE79477CC20E7B69BE421E7BCA1E7
22E7C3AAEB23E7BFA5E925E7C0A6E926E6C0A6E928E7BDA3E82AE7BA9FE62BE7B79CE52CE7C0A7E92DE7BCA2E72FE6BBA1E731E6BFA5E932E6C0A6E9
34E7AC8FDF35E7A587DC36E7AB8DE038E6AC8EE139E7A586DB3AE79374CC3CE69D7DD73EE79777D33FE7A888E040E79E7DD842E7AC8CE343E79E7ED9
44E78C6CC945E77456B247E77B5CB948E78464C14AE79573D24CE77757B54DE78766C44EE67E5EBC50E78E6DCB51E7795AB852E77253B154E79574D2
56E77B5BB957E78060BE59E77252B05AE76A4CA95BE76A4BA95DE77757B65EE78060BE60E67454B261E77F5FBD62E77858B663E77253B065E76849A7
66E77051AF68E77C5CBA69E67A5AB86BE77859B66CE77B5BB96DE77555B36FE66A4CA970E77454B172E77C5CB974E78161BE75E77354B176E77051AD
77E75E419C79E74C2F8A7BE68060BD7CE76245A07EE78464C07EE78464C081E77C5DB981E77C5DB983E6A283D784E79E7DD786E7B295E187E7B496E1
89E6BCA0E58AE6C7ADEA8CE6C8AFEA8DE7D1B9EE8FE7C3A9E790E7D5BDEF91E7DFC9F492E7DEC9F395E7A486D696E7AF93DB97E6AC8FD999E7A98CD7
9AE6A385D49BE7A183D29DE6B398DB9EE7BDA4DF9FE7B298DAA1E7B69CDBA2E7A68AD3A4E79C7FCDA5E7AA90D4A6E6A58AD1A8E79274C6AAE79477C7
ABE7A085CCADE7A88ECFAEE7997DC7AFE7A88FCEB0E6B199D2B2E7B59ED3B4E7AD96CEB5E7A991CCB6E7AA93CCB8E7A38BC7BAE7AD97CBBAE7AD97CB
BCE6BDA9D2BDE7A892C7BFE79880BDC0E7886EB5C2E78B72B5C3E6785FA6C5E7745BA3C6E68871B0C8E7574185C9E7654E91CBE75B4685CCE7634D8D
CDE665508FCEE766508FD0E76A5493D1E65D4886D3E7574380D4E65E4987D6E75F4A87D7E75B4683D9E75C4784DAE75D4985DBE75D4884DDE75D4984
DEE7604B86E0E758447EE1E64B3872E2E74B3872E4E744316AE5E7513E78E7E7503D76E8E74B3971EAE7544179EBE74D3B73ECE74B3970EEE748366D
EFE747366CF1E7443369F2E7402E64F4E7433167F5E7413065F6E73A295EF8E736265AF9E73F2E63FAE7423165FCE63D2D60FEE63D2C5FFFE73C2B5E
00E87459AD01E87B60B403E88569BE05E99F81D605E8997CD107E8A78ADC09E8B499E30AE8B99FE60CE8C5ACEB0DE8BFA5E80EE8C2A8EA0FE8C3AAEB
11E8C5ACEC12E9A082D714E89E80D615E99376CB17E89376CB18E88D71C51AE88367BC1BE89073C81CE89578CD1EE9B297E220E8BCA1E720E8BCA1E7
22E9C1A7EA24E8C1A7E925E8BEA4E826E8BFA5E928E9B194E22AE8B89DE52AE8B89DE52DE8BCA2E72DE8BCA2E72FE8BCA1E730E9BA9FE632E8B599E4
34E8A789DC35E8A082D836E8A385DA37E9AE92E039E9B195E13BE8A182D83BE8A182D83DE8AA8BE03EE89F7FD840E8795BB642E8AF90E443E8C3A6EE
44E8B395E646E9A485DB47E8573B9648E87556B34AE86E4FAC4CE88666C44DE88D6CCA4FE87B5BB950E88463C151E87051AE53E88362C054E98B6AC8
55E88665C457E87E5EBC58E87656B45AE85C3E9B5BE86143A05DE88262C05EE88666C460E88261C061E87454B262E87B5BB964E86547A466E86D4FAC
67E87F5FBD68E88564C269E88564C26BE97758B56CE87455B26EE88060BE6FE87D5DBA71E87A5AB772E86C4DAA73E87253B075E86B4CA876E95E409C
77E8573A9579E85E409C7AE86F50AC7CE86F50AC7EE87F5FBB7FE89978D480E88D6CC881E89171CD83E89E7ED785E8AF91DF86E8AC8DDD88E8BDA2E6
89E8BEA3E68AE8C2A7E78BE8DCC6F48DE8D4BCEF8EE8CCB3EB90E8D5BDEF91E8DFC9F493E8B89DE094E8AE91DB96E8AC8FD997E8AD91DA99E8A78AD6
99E8A78AD69CE8AD92D89DE8B79DDC9EE8C2AAE2A0E8BBA3DEA1E8B196D8A2E8A589D2A3E89E81CEA6E8AC91D4A7E8A68BD0A8E8A58ACFA9E8A489CF
ABE8A287CDADE8A085CBAEE9BFA9D9AFE8AF97D2B1E8B9A3D5B2E9B9A3D4B4E8A68ECBB5E89E84C6B6E8AE97CDB8E8A68EC8B9E9A48DC7BBE8B4A0CE
BCE8A690C6BDE8AB95C8BFE89279BAC0E8937BBAC1E8947CB9C3E9664E95C5E9644C91C6E86D559AC8E85D4789C9E95B4586CAE8513D7CCCE8614B8B
CDE8624D8CCFE865508FD0E865508ED2E8644F8DD3E8574381D4E8584481D5E85C4784D7E85F4A87D9E85D4885DAE85C4783DBE85E4985DDE858447F
DFE8614C88E0E85E4984E1E858447FE2E958447EE4E844326BE5E844316BE7E84D3A73E8E8503D76EAE94B3971EBE9503E76EDE84C3971EEE848366D
EFE848366DF0E847356CF2E949376EF4E8402F65F5E8423167F6E8423166F8E93D2D61FAE83E2D61FBE8423165FCE8433266FDE8423165FFE83B2B5E
00EA8064B802EA8D70C503EAA183D804E99E80D606E9AC8FDF07EAB599E308E9B599E30AE9C5ACEB0CE9BFA5E90CEAC0A7E90EEAC6ADEC10EAA587DB
11EAA082D812EA9E80D614EA9376CB15EA9376CB17E98D71C618EA8367BB19E98367BB1BEA9477CC1DE99679CE1EEABCA1E71FEAC5ACEC21E9BFA5E9
22E9C1A7EA23EAC0A6E925EABFA5E927EAB59AE428EAB79BE529E9B89DE52BEABBA1E72CEABCA1E72DEABBA1E72FEAC1A8EA30E9BA9FE632EAAA8CDE
33EAA385DB35EAA385DA36EAAE92E037E9AE92E039EAC2A9EA3BEAAE91E13CE9B396E33DEAB396E43FE9A080DA40E9A384DB42EAB598E643EA8263BF
44E99C7CD745E99B7AD647E97355B149E97253B04AEA7F5FBC4BE98363C04DE98161BE4EE99877D550EA6D4EAB51EA8161BE53EA8767C554E98B6AC8
56E97A5AB857E97F5FBD59EA6647A45AE95639955CE95739965CE95739965EEA7051AF60E98868C661EA7F5FBC62EA8665C364EA7455B265EA6D4EAB
67EA6D4EAB68E96C4EAB69EA6244A16BEA684AA66DE96547A46EE9694AA76FE9694AA770E96446A272E96345A174EA5A3D9875EA53369176EA5A3D98
78EA7657B379E97859B57BE97152AE7CE97C5DB97DEA8D6DC97FEA8C6CC880EA9576CE82E9AA8CDD83EABFA3E785EAC7ADEA86EAB99DE487EAC3A8E8
89EAC9AFEB8AE9D1B9EF8CEADCC5F38DEADEC8F48EEAE0CAF590EAD8C2F091EAC0A6E493EAB99EE094E9AB8ED996EAAB8ED897EAAE92DA98EAB499DC
9AE9AE93D99BEAB89FDD9DE9BAA1DE9EEAA083D0A0EAAE93D6A1EAA387D1A2EA9C7FCDA4EAA388D0A6EAA186CEA7EAA58BD0A8EAA78CD0A9EAA88DD0
ABEABAA3D8ACE9A48ACDAEEAB8A1D6AFE9BEA8D8B0E9BAA4D6B2EAB29CD1B3EAA78FCBB5EAAF99CEB6EAA38BC7B8E9A48DC7B9E9A48DC7BAEA8C72BA
BCE9A28BC4BEEA8D74B7BFEA9F88BFC0EA927AB8C1EA8169ACC3E9664E95C4EA664E93C6EA594384C8EA5B4586C9EA5C4787CAEA5D4788CCEA543F7F
CEEA675191CEEA675191D0EA65508FD1EA665190D3EA66518FD4E956427FD6EA5A4583D8E95E4986D9EA5E4986DAEA5C4784DCEA5B4683DDEA5E4A86
DEE9594580E0E9604C87E1E95A4681E3EA57437EE4EA4E3B75E5E944326BE7E9513E77E9E9503D76EAE94B3971EBEA4B3971EDEA54417AEEE94C3A71
EFEA4D3A72F0EA47356CF2E949376EF4E9402F65F5EA412F65F6EA402F64F8EA443268F9EA3F2E63FAEA37265BFCEA39295DFEEA433266FFEA433266
00EB896DC101EB8F72C703EBA385DA05EBB195E205EBB195E207EBBEA4E809EBC1A7E90AEBC2A9EA0CEBC4ABEB0DEBC6ACEC0EEBC3AAEB0FEBA486DA
11EB9E80D513EB9376CB14EB9376CB15EB8E71C617EB8266BB18EB8C6FC41AEB9577CD1BEB9678CE1DEBBBA1E71EEBC6ADEC1FEBC1A7EA21EBC0A6E9
22EBC0A6E923EBBCA2E725EBBFA5E927EBBA9FE628EBB99EE62AEBBCA2E72AEBBCA2E72CEBBDA2E72EEBBDA3E82FEBB69BE430EBB79BE431EBAE91E0
33EBA082D734EBA284D936EBAF93E137EBB69BE439EBC1A7E93AEBBDA2E73BEBB59AE33DEBA081D83FEB9A7BD140EBA687DC42EBA686DD43EBA788DD
44EBA282DB46EB8F6FCB47EB8868C448EB7354B04AEB6F51AD4BEB795AB64DEB7758B54EEB7052AE50EB684AA651EB6345A153EB7152AF54EB7E5EBB
55EB7253B057EB7253B058EB7959B659EB7B5CB95BEB5F419E5CEB6748A55EEB6A4CA960EB6E4FAC61EB5F429E63EB6446A264EB6648A565EB6749A5
66EB5E409C68EB593C986AEB6648A46BEB6D4FAB6CEB6648A46EEB6547A36FEB5E419C70EB573A9672EB5D3F9B73EB5C3F9A74EB53369177EB7657B3
78EB7254AF79EB795AB67AEB7859B57CEB8565C17DEB8263BE7FEB9272CD80EBB497E182EBC9AFEC83EBC3A9E984EBC9AFEC85EBCDB3ED88EBDDC7F5
89EBDFC9F58AEBDEC8F58CEBE1CBF58DEBE0CAF58EEBD6BFF090EBCFB7EC91EBC4AAE692EBB99EE094EBCEB7EA95EBB59ADD97EBB59BDD98EBB398DC
9AEBB196DA9BEBB298DA9CEBB69CDC9EEBBFA7DFA0EBAA8FD4A1EBA78BD2A3EBAC92D4A4EBAB90D3A5EBA388CFA7EB9F83CCA8EBA287CDAAEBBBA4D9
ABEBB59ED6ACEBBAA3D7AEEBC7B2DDAFEBC3AEDAB1EBB29BD1B3EBA38AC9B4EB9F86C6B5EB9A81C3B7EB9A81C2B8EB9177BDB9EB967DBFBBEB9F88C2
BCEB7F66AEBDEB795FA8BFEB8E76B5C0EB664F95C2EB6C549AC4EB574284C4EB574284C6EB533E7FC8EB5B4687C9EB5B4686CAEB5A4585CBEB604A8A
CDEB564180CFEB624C8CD0EB644F8ED1EB66508FD3EB695392D4EB65508ED6EB574380D7EB5A4582D8EB5E4986DAEB5D4885DBEB5D4985DDEB5B4783
DEEB5F4A87E0EB5C4883E1EB5C4883E2EB614C87E4EB56427DE5EB4E3B75E7EB44326BE9EB503D77EAEB4D3A73EBEB503D76EDEB503D76EEEB54417A
EFEB4E3B73F1EB48366DF2EB46346BF4EB49376EF5EB47356BF6EB413066F8EB413065FAEB402F64FBEB37275BFCEB36265AFDEB37275BFFEB433266
00ED9C7ED302EDAC90DF03ECAA8DDE04EDB89DE506ECC1A7E907EDC5ACEC09ECC3A9EA0AECBEA4E80BEDC1A8EA0CEDC0A6E90EEDA183D80FECA183D8
11ED9376CB12EC9376CB14ED8064B915ED8165BA17ED9376CB18EC9376CB19ED9578CD1BEDBDA2E71DEDC1A8EA1EECC1A7EA1FEDBEA4E821EDBCA1E7
22EDBFA4E824ECBEA4E825ECBEA4E826EDB79CE528ECC1A7EA29ECBCA2E72AEDBCA2E72CEDBDA2E82EECB99EE62FEDB194E131EDA385DA32EDA082D8
33EDA486DB35ECAE92E036ECB296E237EDC4ABEB39EDBCA1E73AECB094E13CEDB59AE33DECA588DB3FECBFA4EA40ECBEA3E842EC9A7AD343EDB99CE7
45ECC7ACEE46ECBFA3EB47ECAF91E249ED9272CE4AED9474CD4BEC7C5DB94DEDAA8CDD4FEC6447A250ED6E50AC51ED6C4DA953EC684AA654EC6346A1
55EC6144A057EC7959B658EC7E5EBB5AEC8464C25BEC7657B45CEC6B4CA95EED5D409C5FEC573A9561EC61439F62EC6C4EAA63EC6F50AD65EC7757B4
66ED694AA768EC593C9869ED5B3E996BEC5C3F9B6CEC6648A46EED4F338E6FED5F419D71EC6447A272EC6749A574EC6346A175EC6A4CA776EC7051AD
78EC6C4DA979ED7354AF7BED8B6CC47CEDAB8DDD7DEDB597E37FECB497E180ECB395E182EDDBC3F483EDDCC5F584EDD7C0F286EDE1CBF688EDDDC7F4
89EDE0CAF58AEDDCC6F38BEDDCC6F38DEDD8C2F18EECC6ADE890ECC9B1E991ECC7AFE793EDBFA5E294EDC0A7E396ECD3BCEC97ECD3BCEB98EDCEB7E8
9AEDAF94D99BECAC90D79CECAA8ED69EECA589D29FEC9D80CEA1EDA387D0A3ECAE94D5A4EDAF95D5A6EC9B7FCAA7ECA489CEA8ECA388CDA9ECA88ECF
ABEDB9A3D7ADECC7B3DDAEECB19AD2B0ED9A7FC5B1EC9A80C5B2EDA58DCAB4EDA088C6B5ED9A81C2B7ED9E87C3B8EDA48DC5B9ED957CBDBAED765CA5
BCED7D63ADBDED70579FBFED6D549BC0ED685196C2EC675094C3EC60498CC5EC584284C6ED553F81C7EC564182C9ED5C4687CBEC5B4686CCEC5F498A
CDEC523D7DCFED594483D0ED624D8DD1ED644E8DD3ED665190D4EC6A5493D6ED654F8ED7EC574380D8ED584381DAEC604B88DBEC5C4784DDEC5B4783
DFEC5F4B87E0EC594580E1EC5B4782E2EC5D4884E4EC5C4883E5EC55417CE7EC4A3771E8ED493770EAED45336CEBEC4D3A73EDEC4B3971EEEC503D76
F0ED54417AF1ED4E3B73F2ED4D3A72F4EC46346BF5EC4A386EF6ED4A386EF8ED423167F9ED3E2D63FBEC413065FCEC37275BFEED36265AFFEC402F64
00EEA688DC01EEAE92E003EEB99EE504EEC5ACEB06EEC6ADEC07EDC5ACEC09EEC7AEEC0AEEBFA5E90CEEA486DA0DEEA082D70EEE9E80D510EE9376CB
11EE9376CB13EE8064B814EE8165BA15EE8A6EC317EE9779CF18EE9577CD1AEEBCA1E71BEEC0A6E91CEEC2A8EA1EEEBEA4E81FEEC0A6E921EEBFA5E9
22EEBEA4E823EEBBA0E625EEB99EE627EEC4AAEB28EEBBA1E72AEEBBA1E72BEEBEA4E82CEEC0A6E92DEEB599E32FEEAA8DDE31EEA082D732EEA183D9
33EEAE91E034EEB093E136EEC3A9EA38EEBEA4E839EEAC90DF3BEEB89DE53CEEB093E13EEEB59AE33FEEBFA5E840EEB498E342EE9C7DD443EEAD8FE0
45EEA687DD46EE9576D047EE9374CE49EE9171CC4AEE9676D04BEEBC9FE94DEEB496E64FEE8364BF4FEE8364BF52EE7052AE52EE7052AE54EE6447A2
56EE5B3E9956EE5B3E9959EE5639945AEE4F328D5BEE5538935CEE563A955EEE56399460EE4B2F8A61EE4A2E8863EE4B2F8A63EE4B2F8A65EE4D318C
66EE4A2E8968EE492D876AEE4B2F8A6BEE4D318C6CEE4E328C6DEE4E318C6FEE61449F70EE5F419C72EE7052AD74EE6346A174EE6346A176EE7E5EBA
78EE8A6CC279EEB093DF7BEEB597E37CEEB294E17EEEB396E27FEEB699E380EEC7ADEB81EEC9AFEC83EED2BAF084EED2BAF086EEE2CDF788EDDDC7F4
89EDE0CAF58AEEE1CBF58CEEDEC9F48DEED8C1F08FEECEB7EB90EECBB3E991EED0B9EB92EECDB5E994EECEB7E995EECEB7E997EECFB9E998EEC1A8E2
9AEEC4ACE29BEEB89FDC9CEEBAA1DD9EEEC0A8DFA0EEAF95D6A1EEA489D0A2EE9E82CDA4EEA88DD1A5EDA185CDA6EEB59CD6A8EEC1ABDCAAEEB39BD4
ABEEB8A1D6ADEEA78ECDAEEE9D83C7AFEE9D84C7B1EE9A80C4B2EE9A80C4B3EE947AC0B5EEA189C5B6EEA58EC6B8EE957CBDB9EE6D549EBBEE674F98
BCEE624A92BDEE664E95BFEE624C90C0EE614B8EC2EE685194C3EE6C5598C4EE5E488AC6EE5A4486C8EE543E80C9EE594485CAEE5B4687CBEE5C4687
CDEE604A8BCEEE564181D0EE594484D1EE675191D3EE654F8FD5ED6A5493D6EE685291D7EE634E8CD9EE5A4583DAEE5C4784DCEE5F4A87DDEE5A4683
DFEE5C4784E0EE5D4985E1EE5F4A86E2EE57437FE4ED5D4984E6EE5E4A85E7EE54407AE8EE4D3A74EAEE423069EBEE45336CECEE503D76EEEE503D76
EFEE4B3971F1EE54417AF2EE4E3B73F3EE4D3B72F5EE47356CF6EE45346AF8EE48366DFAEE3F2D63FBEE413065FCEE433267FEEE3A2A5EFFEE36265A
00F0B599E301EFB498E303EFC5ACEC05F0C0A6E906EFBFA5E907EFBFA5E908F0C0A6E90AEFBDA3E80BEFA486DA0DEF9E80D60EF09376CB0FEF9376CB
11EF8E71C613F08A6EC214EF8B6EC315EF9275CA17EF9477CC18EF9E81D51AEFBCA1E71BEFC2A8EA1CF0BFA5E91EF0BFA5E920EFBFA5E921EFBFA5E9
22F0B69AE424EFB79CE525EFBCA1E726EFBFA5E928F0BCA2E72AF0BA9FE62BF0B99EE62CF0B599E32EEFAF92E12FEFA688DC30EFA082D832EFA98CDD
33EFAE92E034EFB397E236EFC0A6E938F0A88BDD39F0AE91E03AEFB094E13CEFB094E13DEFBA9FE63FF0B094E040EFA98CDD42F0B296E143EFAB8FDC
44EF9779CE46F09577CE47EF8062BB49F08163BB4AEF7C5EB84CEFA283DA4DEFA687DD4EEFAD8DE150EFB396E251EF896AC353EF8061BD54EF7B5DB8
55F06F51AC57EF7D5DB958EF6B4DA959EF5D409B5BEF4C308A5CF0563A945EF0694BA75FEF4C308A61EF4A2E8963EF4B2F8964EF4E318C65EF4C308B
66F056399468EF492D876AF07A5BB76BEF7455B16CEF8162BE6EF0A484DB6FEF7254AF71F0BC9FE772EF8E6FC673EFA88ADB74F0A98ADE76F0C8ADED
77F0C8ADEC79EFB99CE57BEFCAB0ED7CEFC5ABEB7DEFC8AEEC7FEFC8AEEB81EFC5ABE981EFC5ABE983EFCFB6EE85F0DDC7F486F0E0CAF587EFE1CCF6
89F0DBC5F28AF0D8C1F08CEFDFC9F48DEFD8C2F08EEFD8C2F090F0C8B0E791F0CEB7EA93F0CCB4E894F0C7AFE595EFC7AFE597F0C5AEE498EFC9B2E5
9AF0D3BEE99CEFCAB4E59DEFCCB6E59EF0CAB4E49FF0C8B2E2A1EFBEA7DDA3F0C5B0DFA4EFBEA7DCA6F0C8B3DFA7EFB7A0D7A8EFB29AD4AAEFB69FD5
ABEFB19AD2ACEFA78ECDAEF0A087C8AFEF9F86C7B1EF9A80C4B2EF977DC2B4EFA992C9B5F0856BB4B7F06A519BB8EF8970B5B9EF614892BBEF604990
BCF05D478BBDEF695297BFEF624C8FC1EF624B8FC2F0604A8DC3EF6A5396C4EF675193C6EF5A4486C7F05B4688C9F0523D7FCBEF5B4586CCF0594485
CDEF5B4686CEEF5F4A8AD0F0523E7DD2F0604B8BD2EF614C8BD4EF66508FD6EF685291D7EF65508ED9EF56417FDAEF5A4683DBEF5D4885DDEF5E4986
DEEF5B4683DFEF5D4885E1EF5D4985E3EF55417DE4F056427EE5F05E4985E7F0634E8AE9EF4D3A74EAF04D3A74EBEF412F68ECEF46346DEEEF4D3A73
EFF04D3A73F1F04B3971F2EF544179F3EF4E3B73F5EF4A386FF7F047356CF8EF49376EF9F049376DFAEF433268FCEF402F65FDEF433167FFEF3C2B60
00F1BAA0E601F1C5ACEB03F1BFA5E805F1C0A7E906F1C8B0ED07F1C0A6E908F1BBA0E60AF1A284D90CF09E80D50DF19376CB0EF09376CB10F17F64B8
12F1896DC213F19073C814F19679CE15F19376CB16F19D80D418F1BCA1E71AF0C4AAEB1BF0BFA5E91CF1C1A7E91EF1BDA2E81FF1BFA5E921F1B99EE6
22F1B99EE624F0BA9FE625F1BCA2E727F1BCA1E728F0BCA2E729F1BDA2E82BF1B499E32CF1B397E22EF1A385DB2FF1A082D830F1A284D932F0AE91E0
33F1B69BE435F1C1A7E936F1BEA4E838F1AC8FDF39F1B69BE43BF1B296E23CF1B499E33DF1BCA2E73EF1C0A6E940F1A98BDD41F1B99EE543F0AB8EDD
44F1997CCF46F1AB8EDD47F19376CB48F1886AC14AF18E6FC84BF19071CA4DF09575D04FF19D7DD650F1B89BE651F1BDA0E953F1B89BE754F08567BE
56F18365BD57F16F51AC58F1694CA65AF17557B25BF06A4CA75DF19071CA5EF1A384D95FF19A7BD161F18767C362F16749A464F16C4EA965F16D4FAA
67F056399468F18C6BC86AF1B69AE36BF08868C26DF1BFA3E96EF1BEA2E96FF1BDA1E870F1BDA0E872F1BA9DE673F0B598E475F0BA9DE676F1C2A6E9
77F1C3A8EA79F1C7ACEB7BF1CDB3EE7CF1CEB5EF7DF1D8C1F37EF1DBC4F480F1DBC5F482F0DCC5F483F1E0CAF685F1DAC3F286F0E0CAF588F1C7AEE9
88F1C7AEE98AF0D8C1F08BF1CCB4EA8DF1C9B1E88EF0D1B9EC90F1CCB4E992F1C6AEE593F0CCB4E894F1C7B0E596F1C8B1E597F1CBB4E698F1D3BEEA
9AF0D3BEE99BF1CEB8E69DF1CDB8E59EF1C5AFE1A0F1C8B2E2A1F1C4ADDFA3F0C5B0DFA4F1C8B3E0A5F1C8B3E0A7F1CCB8E0A8F1C6B2DDAAF0BBA4D7
ABF19478C3ADF19B82C6AEF19F86C7AFF1997FC3B0F19E85C5B2F1896EB8B3F1876CB8B5F18167B1B6F1604891B8F1654D95B9F15F488EBBF15A4388
BCF05D478BBDF160498DBFF1644D91C0F1624C90C1F1644D91C3F1634D90C4F1695295C6F15E488BC7F15C4688C9F1533E7FCBF1594485CCF0594485
CDF15C4787CEF05A4585D0F0523E7DD2F1594484D2F0604B8BD4F1634E8DD5F066508FD7F1654F8ED9F1644F8DDAF1584481DCF15A4683DDF15E4987
DFF15D4986E0F15C4885E1F05B4783E2F15B4783E4F056427EE5F157437EE7F15D4984E9F0513D78EAF1503D77EBF04A3771EDF1402E67EEF147356E
EFF1503D76F1F1503D76F2F14B3971F4F1544179F5F14E3B73F6F14E3C73F8F046346BF9F049376DFBF148366DFCF1443369FDF1402E64FFF1423166
00F2C6ADEC01F2C5ACEB03F2C1A7E904F3C9B0ED06F2C0A7E907F2BBA0E608F2A284D90AF29D80D50CF29376CB0DF29376CB0EF28F72C710F28065B9
11F38F72C712F28F72C714F29476CC15F3B79CE416F2B79CE518F2C3AAEB19F2BFA5E91BF2C0A5E91CF3BCA1E71EF2BFA4E81FF2BEA4E821F2BCA1E7
22F2B79CE523F3C4ABEB25F2BCA1E727F2BCA1E728F2BEA4E829F3B69BE42BF2B89DE52CF2AB8EDF2EF2A082D72FF2A284D931F3B195E132F2B397E2
34F2C0A7E935F2C7AFEC36F2B59AE438F2B094E139F2B498E33BF2B69AE33CF2B69BE43DF2C2A9EA3FF2A284D940F3B89DE442F2B094E043F2AC90DE
44F28F72C646F2A588DB47F2B296E149F29375CB4AF28467BD4CF28365BE4DF28264BD4EF29474CE50F2B193E351F2B597E553F2B192E354F2B496E4
55F2B294E457F27E60B859F27153AD5AF37759B25BF2B699E45DF2B193E35EF2A484DC60F27A5CB761F38465BF62F27E5FBA64F2593D9765F27052AD
66F26D4FAA68F2A788DC69F2B294E36AF2B395E36CF2B79AE56DF3B497E36FF2BB9EE770F2BB9EE672F2B89BE574F2BDA1E775F2D1B8F176F2DAC3F5
78F2DFC8F779F2D7BFF37BF3AC8EDD7CF2C8AEEB7DF2CBB1EC7FF2DDC7F581F2D0B7EE82F2D2BAEF83F3BA9FE384F2D2BAEE86F2D3BCEF88F2D3BCEE
88F2D3BCEE8BF2CFB8EB8CF2CFB7EB8DF3D0B9EB8EF2D2BBEC90F2D5BFED91F2CCB4E892F2C3ABE495F2C8B1E595F2C8B1E597F2D0BBE899F2C7B0E3
9AF2BCA4DE9BF2B8A0DB9DF2BBA3DC9EF2C7B1E29FF2D0BBE6A1F2C7B1E0A2F2CDB8E3A4F3CBB7E1A5F2CBB7E1A7F2B9A2D7A8F2A38ACCAAF29479C3
ABF29175C1ACF29C82C6AEF29D84C6AFF2AB94CCB1F3735AA4B2F2937ABDB4F3775EA7B5F2674E98B6F27259A1B8F2644D93B9F3644D93BBF35B458A
BCF25A4488BDF25C458ABFF2654E92C1F2634C90C1F2634C90C3F2614A8DC5F26B5497C6F36C5598C7F25E488BC8F25A4586CBF2564182CCF25A4586
CDF25B4686CEF25B4586D0F25F4A8AD1F2533E7ED3F25A4585D4F2675191D5F2644E8ED7F2675190D9F2695492DAF2644F8DDBF3634D8CDDF25C4785
DEF25F4A87E0F35F4A88E1F25E4986E3F25B4683E4F25E4A86E5F35F4A87E7F25D4984E8F25F4A86E9F2634F8AEBF24F3C76EDF24B3871EEF2402E67
EFF248356FF1F24D3A73F3F24B3971F4F24F3D75F5F2544179F7F24E3C73F8F34E3C73F9F248366DFBF248366DFCF248366DFEF2402F65FFF2402F65
00F3C5ACEC02F4C2A9EA03F4C9B0ED05F4BA9FE606F3BBA0E607F3A284D808F3A082D70AF49376CB0CF39376CB0DF48064B90EF38064B810F3876BC0
11F49275CA13F39477CC14F4B69AE316F3BCA1E717F4C0A6E918F4C0A6E919F4BFA5E91BF4BBA1E71DF4BEA3E81EF4BBA0E720F4B89DE521F3B89CE5
22F3BFA4E824F4BBA1E725F4BDA2E726F3BBA1E728F3BEA4E829F4B499E32BF4A789DD2CF4A385DA2EF4A385DA2FF4AF92E030F4B094E132F4C3A9EA
33F4C1A7E935F4AD90DF36F3AA8CDE38F3B89DE539F3AF93E03AF4B69BE43CF4C3AAEA3EF3A385DA3FF3A98BDD40F4AE92E041F4B195E143F48F72C7
44F49A7CD146F4B398E247F4D0B9F049F3C3AAEA4AF4C2A9E94BF3A98CDB4DF39173C94FF4B194E150F4AD90DE51F4B193E253F4C1A6EA54F4B99CE6
55F3B598E557F4AF91E158F3B69AE35AF4B395E35BF4B294E35DF4A484DB5EF4B193E25FF3BA9DE761F4AB8CDF62F37D5FB964F36C4EA965F4AA8BDD
66F4AB8DDF68F3AA8BDF6AF3BDA0E86BF4AE8FE06CF4AD8FE06EF3B79AE46FF4CBB1EE71F4E0CAF872F4C8AEEC73F4B497E275F3C6ACEB76F4AC8EDE
78F3B79AE379F4B295E07AF4B396E17CF3B79AE27DF3C1A6E77FF4AB8EDC80F3BB9FE482F3B295DF83F3BA9FE384F4B99DE186F3D0B8ED88F3D1BAED
89F4D5BEEE8AF3DAC4F18CF4C8B0E78DF4C7AFE68EF4C3ABE490F4C0A7E292F3C9B1E693F3C6AFE594F3C0A8E195F4C8B1E497F4C1A9E098F3B59BDA
9AF3C4ADE19BF4D0BBE69DF4D1BDE69EF4CBB6E3A0F3C4AEDFA1F4CEB9E3A3F4C7B3DFA3F4C7B3DFA6F49A7FC7A7F49A7FC7A8F39276C3AAF49A80C5
ABF49D84C6ADF49075BEAEF49077BBAFF38469B4B1F47F65B0B2F47960A9B3F3775DA8B5F48870B4B6F47F67ADB8F46C549AB9F4644D93BBF4624B90
BCF45A4489BDF35B4589BFF4644D91C1F3634C90C1F4654E92C3F4654E92C4F4624B8EC6F46A5396C8F45F498BC9F35B4587CAF4594485CCF4543F80
CDF4594485CFF45C4787D0F35A4585D2F45B4585D3F3574282D4F4584383D6F4634E8DD8F466508FD9F4685291DAF4695392DCF4614B8ADDF35A4583
DEF45A4683E0F4614C8AE1F45F4A87E2F35F4A87E4F45B4783E6F45F4B87E7F35A4681E8F45C4783EAF3604C87EBF45F4B86ECF4594580EEF34A3771
F0F4402E67F1F448366FF2F34D3A73F4F34B3971F5F44C3971F6F3544179F8F34E3C73FAF347356DFBF447356CFCF348366DFDF447356CFFF3402F65
00F5C2A8EA02F5C9B0ED03F5C3AAEA05F5A183D806F59F81D607F59D7FD508F59A7DD20AF59376CB0BF58F72C70DF58064B90EF58569BD10F59275CA
11F59577CC13F5B69AE314F5BBA1E715F5C6ADEC17F5BFA5E918F5BFA5E91AF5BCA1E71BF5BFA5E91CF5BFA4E81EF5B195E21FF5B69BE421F5C0A6E9
22F5BCA2E723F5BCA1E725F5BBA0E726F5BFA5E928F5B498E329F5B59AE42BF5A486DB2CF5A082D72DF5A284D92FF5AF92E131F5C1A8EA32F5C1A7E9
33F5C7AEEC35F5A386D936F5AF93E137F5B89CE539F5B094E13BF5C2A9EA3CF5B79CE43DF5A587DB3FF5B89DE440F5AC8FDE42F59578CC43F59174C9
44F5A082D746F5CBB3ED47F5CDB5EE49F5C3AAE94AF5C3AAE94BF5B499E24DF5B398E14EF5AA8EDB50F59D80D351F59779CE53F5BBA0E654F5B99DE6
56F5C4AAEB57F5B89CE558F5B497E35AF5BA9DE65BF5C3A8EB5DF5CEB5F05EF5C1A6EA60F5AF91E160F5AF91E162F5B396E363F5BFA3E966F5C8ADED
67F5C7ADED68F5CEB5F069F5CAB0EE6BF5CDB4EF6CF5C5AAEB6DF5CEB4EF6FF5D6BEF371F5BA9EE572F5B598E274F5B396E175F5B396E176F5B599E2
78F5B598E179F5AE90DE7BF5B396E07CF5AF92DE7EF5B69AE17FF5B89CE280F5B194DE81F5AB8EDB83F5B195DE85F5B498DF86F5AD90DB88F5C1A8E4
88F5C1A8E48BF5CFB9EB8BF5CFB9EB8DF5C7B0E68EF5C1A9E390F5C4ACE491F5BAA1DE93F5C1A9E194F5BBA3DE96F5BFA7DF97F5CCB6E598F5CDB7E5
9AF5D2BDE79BF5D1BDE79CF5D0BBE69EF5C4AEDFA0F5C3AEDEA1F5BEA8DBA2F5B8A1D7A4F5A389CCA6F5987DC6A6F5987DC6A8F59F85C8AAF5997FC4
ABF5A088C7ACF58F75BDAEF58A6FB9AFF57F65AFB0F58168B1B2F58067AFB4F57B62AAB5F5866DB3B6F5876FB3B8F5695197B9F56B5399BAF5644D93
BCF55C458ABDF55A4488BFF55E478BC1F5654E92C2F5624C90C3F5634D90C4F5624B8FC6F5685194C8F5624B8EC9F55E488ACAF55B4587CCF5523D7E
CDF5564182CEF55A4586D0F55B4586D2F5604A8AD3F5564181D5F5594484D6F5654F8FD7F5634E8DD9F566508FDAF5654F8EDBF56A5493DDF55B4684
DEF5574380E0F55D4886E1F5624D8AE3F55A4683E4F55E4986E5F55B4783E6F55D4985E8F5594480E9F55C4783EBF5604C87EDF558447FEEF54F3C76
EFF54E3B75F1F5402E67F2F549366FF3F54F3C75F5F5503D76F7F54F3C74F8F5534079F9F54F3C74FAF54E3C73FCF547356CFDF548366DFFF549376E
00F7CBB3EE01F6C9B0ED03F79F81D604F6A082D706F79A7CD207F79476CC09F78F72C70AF78165BA0CF68064B90DF79073C80EF69073C80FF69275CA
11F69678CE12F6B397E214F7C1A7EA16F6C0A6E917F7C0A7E918F7BEA4E81AF7C0A5E91BF6BFA5E91DF7B99EE61EF7B79BE51FF7C0A6E921F7BCA1E7
22F6BCA2E724F6BCA1E725F6BBA1E726F7B69BE428F7B296E229F6AC8FDF2AF7A284D92CF6A183D92DF7AE92E02FF6B195E230F6B99EE631F6C5ACEB
33F7AF93E135F7AF93E136F7B296E238F7B69AE439F6B599E33BF7B094E03CF7A487DB3DF6A588DB3FF7AC8FDF40F7B79CE442F79174C943F69A7DD2
44F6A588DB46F7CDB5EE47F6C8B0EC49F6C2A9E94AF7B69BE34CF7B398E14DF7AC90DE4EF7AC90DE50F6A98CDC51F6AC8FDE53F6B79BE454F7B296E0
55F6B296E257F7A789DC58F6B69AE45AF7AD90DF5BF7B093E15DF6B99DE65EF7B396E25FF6C2A7EA61F7BB9FE662F6BEA2E864F6B79AE466F6B497E3
66F6B497E368F6B294E26AF7BFA3E76BF6BA9EE66CF7B295E16DF7BB9FE56FF6B598E270F6BA9EE572F6B193E073F6AF91DF74F7BDA2E676F6BEA3E6
77F6C1A7E879F7C2A8E77AF6B69AE17CF6B79BE17EF6B498E07FF6B397DF80F6BCA1E382F6B69AE083F6B297DE85F6B195DD86F6A486D687F6A98CD8
89F6BDA3E28AF6C8B0E78BF7B499DC8DF6D7C2EE8FF6C8B1E690F7C5AEE391F6C1A9E292F7CEB8E795F6CCB6E696F6CFBAE797F6C6B0E299F7C2ACDF
9AF7B79FD99BF7B299D69DF6CAB5E29EF6C7B2E0A0F79C80C9A1F6A48ACEA2F6A389CDA4F7B39DD3A5F7B19AD1A6F7957AC3A8F7A38BC9A9F6A38BC8
ABF78268B2ADF77C63ACAEF68066B0AFF67960A9B1F6846BB3B2F6866DB4B4F78168AFB5F67F66ADB6F68870B4B8F66E569CB9F66C549ABAF6644D93
BCF6624B90BEF6594387BFF75B4589C0F6634C90C2F7644E92C3F7634C90C4F7624C90C6F7604A8DC8F66B5497C9F7664F92CAF75F498BCCF7584385
CEF7543F80CEF6584384D0F75B4687D2F65B4586D3F75B4686D4F75D4787D6F65C4686D7F7614C8BD8F7624C8CDAF765508FDCF7675190DCF66B5594
DEF6584381E0F7584381E1F75B4784E3F7604B89E4F75D4986E6F65C4783E7F75B4783E8F65F4A86E9F75E4A86EBF75C4783EDF65B4782EEF75A4681
F0F64E3B75F1F643316AF2F6402E67F4F64F3C75F5F74F3C76F6F6503D76F8F64F3C74FAF64F3C74FAF7534078FCF74E3C73FEF747356CFFF748366D
00F8C5ACEB01F8B498E303F8A082D704F89E80D505F89A7CD107F89376CB08F88F72C70AF88064B80BF88468BC0DF89275CA0EF89477CC10F79679CE
11F8BCA1E713F8C2A8EA14F8C0A6E915F8BEA4E817F8BFA5E918F7BEA4E81AF8BEA4E81BF8BEA4E81DF8B79CE51EF8BFA5E920F8BBA1E720F8BBA1E7
22F8BCA2E724F8BBA0E725F8B99EE626F8B498E328F8A88ADD29F8A385DB2BF8A183D92CF8AD90E02DF8AF93E12FF8C2A8EA30F8C1A7E932F8BBA0E6
33F8A587DB35F8B79CE436F8AF93E038F8B69AE439F8BEA4E73AF8BFA5E83CF8A78ADC3DF8BA9FE53EF8AD90DF40F7B79CE441F88F72C743F8A588DB
44F8B397E146F8C6AEEB47F8C5ADEB48F8C2A9E94AF8AB8EDD4CF8B398E14DF8AE92DF4FF8A88BDB50F8A98CDC51F8B296E053F8AF93DE54F8AE92DE
56F8AB8EDD57F8B499E158F8AE92DF5AF8AA8CDD5BF8AE91DF5DF8B093E05EF8AC8EDE5FF8AB8EDE61F8AA8CDD62F8B89CE464F8B599E365F8BA9EE5
67F7B699E368F8B092E06AF8B599E26BF8BA9EE46CF7B295E16DF8B194E06FF8B599E271F8BBA0E572F8BBA0E573F8BA9FE475F8B296E077F8BBA0E4
78F8B599E079F8AE91DD7BF8A688D97CF8A689D97EF8B397DF7EF8B397DF80F8AD91DB81F8B397DE83F7AF93DC85F8AE92DA86F8B297DC87F8B89EDF
89F8B79DDE8AF8B59BDD8CF8C2AAE38DF8C8B1E58EF8C6AFE490F8C3ACE291F8C8B2E493F8CBB5E594F8C6AFE296F8C6AFE197F7CBB6E498F8B69ED9
9AF8B8A1D99CF8A48ACE9CF8A48ACE9EF8A88ECFA0F8A78ECEA1F8A991CFA2F8A890CEA4F87E64AFA5F8977DC4A7F89177BFA8F8977EC1AAF8876EB5
ABF8866CB6ACF8866CB6AEF8735AA3AFF8755CA4B0F87860A8B2F88369B1B4F88269B1B5F87C63AAB7F88970B4B7F88970B4BAF86D559BBBF8644D92
BCF8654E93BEF85A4489BFF8584287C0F75D468BC1F8624B8FC3F8644D91C4F8624C8FC6F8604A8DC8F8675194C9F86C5598CAF85F498CCBF85D4789
CDF8554081CEF8523D7ED0F85A4586D1F85B4687D3F85A4585D5F8584383D6F8533E7ED7F8594483D9F8634E8DDAF8644F8EDBF7675190DDF8685291
DFF8624D8BE0F856427FE1F8594582E3F85F4A88E4F8604B88E5F85D4885E7F85C4784E8F75D4985EAF85D4985EBF856427DECF75D4884EEF8604B87
EFF85A4681F1F8503C77F2F84E3A74F3F8422F69F5F847356EF7F84C3A73F8F8503D76F9F84C3972FBF8534078FCF84F3C74FEF84A386FFFF748366D
00F9B195E101F99D7FD503FA997CD104F9997CD106F99376CB07F98F72C709FA8468BD0AFA9174C90CF99275CA0DF99477CC0EF99678CD10F9BDA3E8
11F9C0A6E913F9BFA5E914F9BFA5E915F9C1A7EA16F9C0A6E918FABEA3E81AF9BDA3E81BF9B498E31CF9B89DE51EF9BFA5E91FF9BBA1E721F9BCA2E7
22F9BBA0E724F9B99EE525F9B498E327F9AB8DDE28FAA283D929F9A082D72BFAAE92E02DFAB79CE42DFAB79CE42FFAC1A7E930FAC2A9EA32F9AC90DF
33FAB094E135FAAF92E036F9B094E138F9B89DE539FAB99EE53BF9A183D83CF9B79CE43DF9B498E23FF9B79CE440FA8E72C642F9A082D743F9A88ADC
45F9CDB5EE46F9C1A7E848F9C2A9E948F9C2A9E94AF9A88BDC4CF9AD91DE4DF9AE92DF4EF9A88BDB50FAB297E051FAB094DF53F9AD91DE54FAAA8EDC
55F9A98CDB57FAB99FE358FAB99FE35AF9B296E05BF9B89DE35DFAB195DF5EF9B195E05FF9B296E061F9B498E162FAB59AE263F9B397E166F9B79BE3
66FAAC8FDD68F9AF92DF69FAB99EE36AF9B295E06CF9BDA2E66EFAB99EE370F9AA8DDC70F9AA8DDC72F9B498E173FAAF92DD75F9BAA0E376FAA88BDA
78F9AF92DD79F9B296DF7BFAB89DE17CF9BA9FE27DF9B499DF7FF9AF93DC80F9AD91DB82FAA487D583FAA98DD884F9B79DDF86F9B297DC87F9B399DC
89F9B59BDD8AF9B69CDD8CF9A88CD58DF9A286D28EF9AA8FD690FABBA3DD91F9C1AAE093F9BEA6DE95F9C4AEE095F9C4AEE097F9B59DD899FAA78ED0
9AF9A288CE9BFAA48ACE9CF9A186CC9EF9AE96D2A0F9A48BCCA1F9AA92CEA3F9987EC3A4F9A38CC8A5F99A81C4A6F9977EC2A8F9977FC0A9F97B62AB
ABFA8369B3ACF9886EB8AEFA7D63ACAFFA745BA3B0F97A61A9B2FA876DB5B3F9856CB3B5F98067AEB7F9886FB4B7F9886FB4B9FA7C63AABBF96A5399
BCF9644D93BDF9654E93BFFA5A4489C0FA584286C2F9664F93C3F9644E92C4F9644D91C6FA644D91C8FA604A8DC9F9695396CBF95F498BCCF95C4688
CDF95A4586CFF9533E7FD0F9584384D2F9594484D3F95C4687D4F95B4686D5F95F4A8AD7F9554080D9F9665090DAFA644E8EDBF9644F8EDDF9675190
DFFA6B5594E0F9604B89E1FA5B4684E2F95A4683E4F9604B89E6F95B4784E7F95E4986E8F95C4784EAFA5B4783EBF95C4884ECF956427DEEF95D4884
EFFA5D4884F1FA5D4883F2FA56427DF4F9412F68F5FA423069F6F948356EF8FA4F3C75FAF94C3972FAF94C3972FCF9523F78FDFA523F77FFFA4E3C73
00FBA082D701FB9E80D503FB9477CC05FA9376CB06FA8F72C707FA8266BB09FB9275CA0AFB9477CC0CFA9477CC0DFBA385D90EFAA486DB0FFBBBA0E7
11FBBFA5E913FBBFA5E914FBC0A7E916FBBFA5E917FBBEA4E819FBB195E219FBB195E21BFBB99EE61CFBC3A9EA1EFBBCA2E71FFABCA2E721FBBEA4E8
22FBC0A6E924FBB69AE425FAB89DE526FBA789DD28FBA082D829FBA183D92BFBAF93E12CFBB498E32EFBC1A7E92FFBC6ADEC31FBA88ADD32FAA183D7
33FBB99EE535FBB296E236FAB094E138FBC4ABEA39FAB99EE53BFBB99EE53CFABCA2E63DFBAD91DF3FFB9074C840FB9275CA42FBA88ADC43FBC9B1EC
44FAD1BAF045FBC0A6E848FBBCA2E649FBA486D94AFBB499E24BFBAD90DE4DFBA88BDB4EFAA88BDB50FBB195E051FBAE92DE53FAAD91DE54FBA689DA
55FBA78ADA57FBBAA1E459FABAA0E35AFAB69CE15BFBAF93DD5DFBA98DDA5EFBA98DDA60FAB99EE361FAB296E062FBB095DE63FBB397DF65FBB195DF
67FBBDA3E568FBBBA0E46AFBBBA0E46BFABA9FE46CFBBEA4E56DFBB59AE16FFBAD91DD70FBA98CDB72FBA284D674FB9D7FD375FBA88BD976FAA88BDA
78FB9A7BD079FB896BC27BFAB89DE17CFBC2AAE57DFAB297DD7FFABDA3E280FBBBA2E182FBB99FDF83FBBCA3E184FBBEA6E286FBAD92D988FAB298DB
88FAB298DB8AFBA98ED68BFBA387D28DFAAB90D68FFBB097D88FFBB097D892FBB39AD892FBB39AD894FBA78DD195FBA389CF97FB9A7ECA98FB987DC9
9AFAA78ED09BFAA48ACE9CFAAB92D19EFBA188C99FFB9F87C6A1FA9D84C7A2FB775EA8A4FB7E64AFA5FB7C62ADA6FB886EB8A8FB9F87C4A9FB8F76BC
ABFB8168B1ACFB866CB5AEFA7D63ACAFFB745BA4B1FB7960A9B2FB856BB3B4FB856BB3B5FB8269B1B6FB7F66AEB8FA8970B4B9FB846CB1BBFB695197
BCFB6A5398BEFB654E93BFFA5A4489C1FB5C458AC2FB5C468AC3FB654E93C5FB654E92C6FB634C90C8FB624B8EC9FA685194CBFA634D8FCCFB5E488A
CDFA5A4486CFFB553F81D0FB523D7ED1FB564182D3FB5C4687D5FB5A4585D6FB5F4989D7FB5A4484D8FB523D7DDAFA644E8EDBFA644E8EDDFA675190
DEFB665190E0FB6A5493E1FB654F8EE3FB584381E4FB5A4582E5FA624C8AE7FA5B4683E8FB5A4683EAFB5B4783EBFB5C4783EDFB5A4681EEFB58447F
EFFB5E4985F0FB5C4883F2FA56427DF4FB4E3B75F5FA423069F7FB412F68F8FB493770F9FB4F3C75FBFB503D76FCFA4E3C74FDFB4E3C74FFFB513E76
00FC9E80D502FC9477CC03FC9376CB05FC8367BC06FC7F63B807FC8569BD09FC9577CD0AFC9477CC0BFC9578CD0CFCA184D80FFDC0A6E910FCBFA5E9
11FCC0A6E912FCBFA5E914FCBCA1E716FCBFA5E917FCBEA3E818FCB69AE41AFCB79CE51CFCC0A6E91DFDBCA1E71EFCBDA2E81FFCBCA1E721FCBCA1E7
22FCB99EE624FCB094E125FDA587DC27FC9F82D728FCA284D929FCAA8CDE2BFCB195E22CFCBA9FE62DFCC4ABEB2FFCBDA3E730FCAD90DF32FDB79CE4
34FCB195E135FCB79BE436FCB69AE438FCB69AE339FDA385DA3AFCA78ADC3CFCAB8EDE3DFCB296E13EFD9073C740FC9C7ED342FCB296E143FCD0B9F0
45FCC5ACEA46FCC2A9E947FCC1A7E849FCAA8DDD4AFCB59AE24BFDAE92DF4DFCA88BDC4FFCAF93DF50FCB195DF51FCAF94DF53FCAD91DD54FCA98DDB
56FCB69BE157FCBAA0E358FCBDA4E55AFCB49AE05CFCAA8EDB5DFCA88CDA5EFCA98CDA60FCA488D861FCA88CD963FCB89EE164FCB69CE065FCBAA0E2
67FCB398DF68FCBBA2E369FCBEA4E46BFCB095DE6CFCAF94DD6EFCB398DF6FFCB398DF70FCB094DD72FCAE92DC74FCA386D475FC997BCF76FC9679CC
78FDAC91D979FC8669BF7AFC8164BA7BFC7F62B77DFC8C70C17FFCC2AAE480FDAF94D981FCB69CDD83FCAD92D985FCA68AD586FCA286D387FC9E81D1
88FC9E82D08AFCA98ED58CFCB49ADA8DFCAC92D68EFCAB91D590FCA58AD191FCA48AD093FCA389CF94FCA489CF96FCA085CC97FCA187CC98FCA086CC
9AFC8F75BE9BFC7E65AF9DFC987FC49EFC866CB8A0FC8167B2A1FC7A60ABA2FC785EA9A3FC785EA9A5FC8167B1A7FCA18AC6A8FC9D85C3AAFC7B62AB
ABFC8167B1ACFC846BB4ADFC886EB8AFFC785FA8B1FC755CA4B3FC866DB5B3FC866DB5B5FC8269B0B6FC8269B0B8FC836AB1B9FC8970B4BBFD725AA1
BCFC6D559BBEFC654E93BEFC654E93C0FC5A4489C1FC584286C3FD5C468AC5FC644E92C6FC624C90C8FC624C8FC9FD604A8DCAFC675093CCFC675193
CDFC5F498BCEFC5B4688D0FC533E7FD1FD523D7FD3FC5B4687D4FC594485D6FC5B4586D7FC604A8AD9FC543F7FDAFC594484DCFC644E8DDDFC644F8E
DEFD644F8EE0FC685291E1FC675190E2FC644F8DE4FC574381E6FC5E4986E7FC624D8AE8FC5E4986E9FC5B4683EBFC5B4783ECFC5C4884EEFC594581
EFFC584480F1FD5C4884F3FC5E4984F4FC55417CF5FC4E3B75F7FC45326CF8FC412F68FAFC4F3C75FBFC4C3A73FCFC503D76FDFC4C3972FFFC523F77
00FE9477CC01FD9477CC03FE8467BC04FD8367BC05FE8568BD07FD9376CB09FD9477CC0AFE9A7DD10BFEB79CE50CFEBCA1E70EFDC4AAEB10FEBFA4E8
11FEC0A6E913FDBCA2E714FDBFA5E916FDBFA5E917FEBA9FE618FDBA9FE61AFEBFA5E91BFEBCA1E71CFDBBA1E71EFEBCA1E71FFDBAA0E620FEBDA2E8
23FDB89DE524FEA789DD25FDA587DC26FDA082D828FEAE92E029FEAF93E12AFEB498E32CFEC1A8EA2EFEBA9FE62FFDB397E230FEAE92E032FDB79CE4
33FEB094E135FEB89CE436FDBCA2E738FDAA8DDE39FDA385DA3AFDB89DE43CFDAF92E03DFDB79CE33FFE9C7FD440FDA083D742FDC8B0EC43FEC4ABEA
44FECAB1ED46FEC2A9E947FEB397E149FEB398E14AFEAC90DE4BFEAE92DE4DFEA78ADB4FFDB397E04FFEB196E051FEAE92DE53FEA689DA54FDA88CDB
55FDAA8EDC57FEBCA3E458FEB79DE25AFEAE93DD5BFEA88BDA5CFEAA8EDB5EFDA589D85FFEA68AD961FDAA8EDA62FDB89FE164FDB59BDF65FDB49ADF
67FEB49ADE68FEB79EE069FEBAA1E16BFDB398DE6CFDAA8EDA6EFDB79DE06FFDAE92DB71FDAE93DB72FDB195DD73FEAE93DA75FEB49ADD77FEB59BDD
78FEB69DDE79FD9D80D17BFEB197DB7CFEB197DB7EFEAA8FD77FFEAC92D881FDA78BD682FEA68BD483FEA98FD684FDA68BD586FDAA8FD688FDB096D8
89FEA88ED38AFDB198D88CFEB098D68DFDB198D78FFDA58AD090FDA186CE91FDA48ACF92FDA388CE94FDA289CD95FDA187CC97FDAD96D198FE9C83C8
9AFE69509C9CFE755CA79DFD8E73BE9EFD8A6FBAA0FE8268B3A1FE7E64B0A2FE7960ABA4FE7A61ABA5FE7F65B0A6FD7E64AFA8FE9C84C3AAFE8F76BC
ABFE7A61ABADFE856BB5ADFE856BB5AFFE836AB3B1FD755CA4B2FE7A61A9B3FE8269B1B5FE866DB4B6FD8269B1B8FD7F66ADB9FD8970B4BAFD836AB1
BCFE6A5399BEFE644D92BFFE654E93C0FD5D478BC2FD5C458AC3FD5C468AC4FE5F498DC6FE644E92C7FD624C8FC9FD604A8DCAFE614B8ECCFE695396
CDFD614A8DCFFE5D4789D0FE5B4687D1FE543F81D3FD594485D4FE5A4586D6FE5B4686D7FE5A4586D9FD513C7CDAFD564181DBFD594484DDFE634D8D
DEFE644E8EE0FE675190E1FD695392E3FE66508FE4FD56417FE5FE56417FE7FE5C4784E8FE604B88EAFD5B4783EBFE5C4784ECFD5C4783EEFE5D4985
EFFD594480F0FE594480F2FE5C4883F4FE65508CF5FD54407BF7FE4E3B75F8FD44326BF9FE44326BFBFE4B3872FCFD4C3A73FEFE503D76FFFE4C3A72
00FF9376CB01FF8F72C703FF7F63B804FF8468BD05FF9174C908FF9477CC09FF9C7FD30AFFB79CE50BFFBCA1E70DFFC1A7EA0EFFC0A6E910FFC0A7E9
11FFBFA5E912FFBDA3E814FFBEA4E815FFBDA3E817FFB89DE518FFBBA1E71AFFBCA2E71BFFBCA2E71DFFBCA1E71EFFBEA4E820FFB69BE421FFB69AE4
22FFB296E223FFA789DD25FFA082D727FFAB8EDF28FFAE92E029FFB295E22BFFC4ABEB2CFFC0A6E92EFFAD91DF2FFFA486DA31FFB498E332FFAF92E0
34FFB59AE334FFB59AE336FFBDA3E737FFA487DA39FFB89DE43AFFAE92E03CFFB59AE33DFF8F72C73EFF9376CA40FFA78ADC41FFC8B0EC43FFBDA3E7
45FFC2A9E946FFC2A8E947FFA487D948FFAE91DE4AFFAE92DF4CFFA88BDB4DFFA88BDB4EFFB196E050FFAF94DF51FFAD91DD53FFAD92DD54FFA78ADA
55FFB69BE257FFBDA4E559FFB59AE15AFFAC90DC5BFFA88CDA5DFFA98DDA5EFFA487D85FFFA68AD961FFB095DD63FFB99FE163FFB99FE165FFB095DD
67FFB49ADE68FFB89FE069FFBAA2E16BFFB89FE06CFFBBA2E16EFFB79EDF6FFFB69DDE71FFBBA2E072FFAE94DA74FFAA8FD775FFAD93D977FFAE94D9
78FFAF96D979FFAF95D97AFFB198DA7CFFAF95D87DFFAD93D77FFFA98ED580FFAF95D782FFA288D183FFA58BD285FF9E83CE86FF9D81CD88FFA186CF
89FF9B80CC8AFF9E83CD8BFF9D82CC8DFFA48BCF8EFFA88FD190FFA38ACE91FFA78ECF93FFA187CC94FFA38ACD95FF9E85CA97FFAD96D198FF9E85C9
9AFF6E55A19BFF7158A49DFF7B61AD9EFF9379C2A0FF7E64AFA1FF7F65B1A3FF765DA8A4FF785FAAA5FF7D63AEA6FF7F65AFA8FF9D85C4A9FF9D85C3
ABFF7B62ACACFF8167B1AEFF886EB8AFFF8369B2B1FF735BA3B2FF735BA3B4FF876DB5B5FF846AB2B6FF856CB3B8FF7D64ABB9FF7F66ADBAFF8970B4
BCFF7159A0BDFF695197BFFF644D93C0FF654E93C2FF5B4589C3FF5B4589C5FF644D91C6FF664F93C7FF644D91C9FF644D91CAFF604A8DCCFF685194
CDFF6B5497CFFF5F498BD0FF5A4587D2FF533E7FD3FF533E7FD4FF584384D6FF594485D7FF5B4687D8FF5A4585DAFF574282DCFF584383DDFF614B8B
DFFF644F8EDFFF644F8EE1FF665190E2FF665190E4FF644F8DE6FF574280E7FF5A4683E8FF5C4784E9FF614C89EBFF5C4784ECFF5D4985EEFF5B4783
EFFF5D4985F1FF584480F2FF5C4783F4FF604C87F5FF624D89F6FF5D4983F8FF4E3A74F9FF493670FAFF45326CFCFF4C3972FEFF4C3A72FFFF503D76
}
\endgroup

\clearpage

\numberwithin{lemma}{section}
\setcounter{equation}{11}
\setcounter{definition}{3}
\setcounter{theorem}{1}
\setcounter{lemma}{3}
\setcounter{figure}{4}
\setcounter{footnote}{1}
	\newpage
	\part*{Supplementary Information}
	\addcontentsline{toc}{part}{Supplementary Information}
	\makeatletter
	\def\equation@qed{\quad\hbox{\qedsymbol}}
	\makeatother
	\AddToHook{env/subequations/begin}{%
		\setlength{\abovedisplayskip}{5pt plus 2pt minus 1pt}%
		\setlength{\belowdisplayskip}{5pt plus 2pt minus 1pt}%
		\setlength{\abovedisplayshortskip}{3pt plus 1pt}%
		\setlength{\belowdisplayshortskip}{4pt plus 1pt}}

	\topic{Organization}
	Appendix~\ref{app:analysis} proves Lemma~\ref{est:grid}. Appendices~\ref{app:orbital-estimates}, \ref{app:cumulative}, and~\ref{app:correction} prove Lemmas~\ref{cl:orb-passage}, \ref{cl:orb-phase}, and~\ref{cl:orb-distance-linear}, respectively. Appendix~\ref{app:return-proof} proves Lemma~\ref{est:return}. Appendix~\ref{app:physical} proves Corollary~\ref{cor:physical-scales}. The \hyperref[sec:average-prediction]{last section} proves Lemma~\ref{lm:average-source} and Corollary~\ref{cor:average}. The following diagram illustrates the structure of the proof of Theorem~\ref{th:main}; it shows one use of each statement, not every dependency.
	\begin{center}\begin{minipage}{\linewidth}
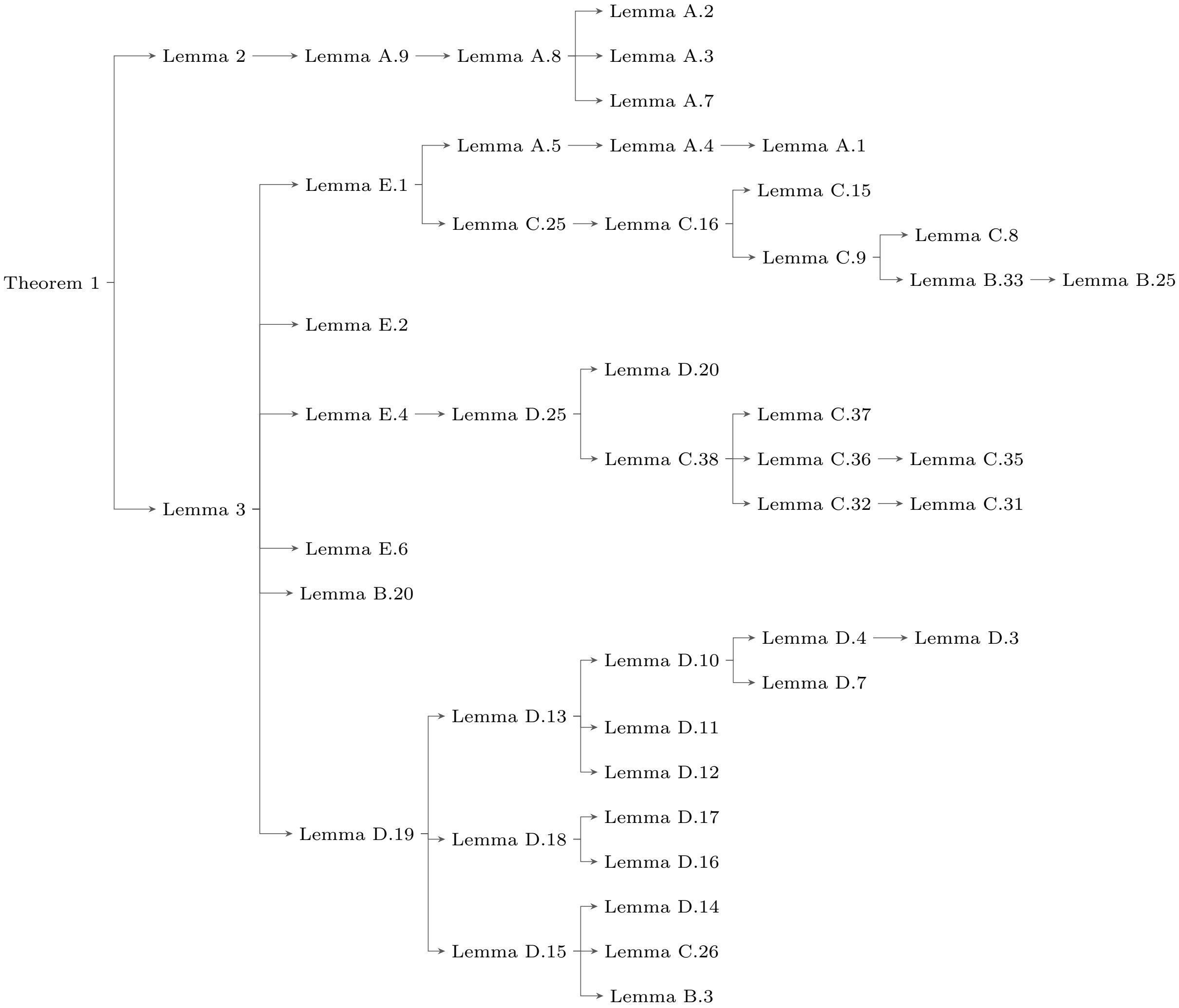
\centering
			\begin{tikzpicture}[x=1mm,y=1mm,proofnode/.style={font=\fontsize{7.3}{8}\selectfont,inner xsep=.8mm,inner ysep=.6mm,fill=white,align=center},proofedge/.style={-{Stealth[length=1mm,width=.85mm]},line width=.3pt,black!65}]
				\node[proofnode] (p0) at (82.86,0.00) {Lemma~\ref{lm:bit-arithmetic}};
				\node[proofnode] (p1) at (82.86,-6.08) {Lemma~\ref{lm:word}};
				\node[proofnode] (p2) at (82.86,-12.16) {Lemma~\ref{cl:orb-algebra}};
				\node[proofnode] (p3) at (62.14,-6.08) {Lemma~\ref{cl:grid-circuit}};
				\node[proofnode] (p4) at (41.43,-6.08) {Lemma~\ref{cl:grid-integer-output}};
				\node[proofnode] (p5) at (20.71,-6.08) {Lemma~\ref{est:grid}};
				\node[proofnode] (p6) at (103.57,-18.24) {Lemma~\ref{lm:letters}};
				\node[proofnode] (p7) at (82.86,-18.24) {Lemma~\ref{th:word}};
				\node[proofnode] (p8) at (62.14,-18.24) {Lemma~\ref{lm:terminal}};
				\node[proofnode] (p9) at (103.57,-24.32) {Lemma~\ref{lm:full-drift}};
				\node[proofnode] (p10) at (124.29,-30.40) {Lemma~\ref{lm:prefix-conic}};
				\node[proofnode] (p11) at (145.00,-36.48) {Lemma~\ref{lm:state-segment}};
				\node[proofnode] (p12) at (124.29,-36.48) {Lemma~\ref{cl:orb-passage}};
				\node[proofnode] (p13) at (103.57,-33.44) {Lemma~\ref{cl:orb-prefix}};
				\node[proofnode] (p14) at (82.86,-28.88) {Lemma~\ref{cl:orb-drift}};
				\node[proofnode] (p15) at (62.14,-28.88) {Lemma~\ref{lm:between-cuts}};
				\node[proofnode] (p16) at (41.43,-23.56) {Lemma~\ref{cl:return-terminal}};
				\node[proofnode] (p17) at (41.43,-42.56) {Lemma~\ref{cl:return-clear}};
				\node[proofnode] (p18) at (82.86,-48.64) {Lemma~\ref{lm:retrograde}};
				\node[proofnode] (p19) at (103.57,-54.73) {Lemma~\ref{cl:far-phase-error}};
				\node[proofnode] (p20) at (124.29,-60.81) {Lemma~\ref{lm:energy-moments}};
				\node[proofnode] (p21) at (103.57,-60.81) {Lemma~\ref{lm:phase-taylor-integral}};
				\node[proofnode] (p22) at (124.29,-66.89) {Lemma~\ref{cl:passage-increment-error}};
				\node[proofnode] (p23) at (103.57,-66.89) {Lemma~\ref{cl:orb-work}};
				\node[proofnode] (p24) at (82.86,-60.81) {Lemma~\ref{cl:orb-phase}};
				\node[proofnode] (p25) at (62.14,-54.73) {Lemma~\ref{cl:orb-distance-linear}};
				\node[proofnode] (p26) at (41.43,-54.73) {Lemma~\ref{cl:return-distance}};
				\node[proofnode] (p27) at (41.43,-72.97) {Lemma~\ref{lm:launch-encoding}};
				\node[proofnode] (p28) at (41.43,-79.05) {Lemma~\ref{lm:rounded-launch}};
				\node[proofnode] (p29) at (124.29,-85.13) {Lemma~\ref{lm:fixed-factorization}};
				\node[proofnode] (p30) at (103.57,-85.13) {Lemma~\ref{cl:squarefree-graph}};
				\node[proofnode] (p31) at (103.57,-91.21) {Lemma~\ref{lm:exact-weights}};
				\node[proofnode] (p32) at (82.86,-88.17) {Lemma~\ref{cl:orb-integrate}};
				\node[proofnode] (p33) at (82.86,-97.29) {Lemma~\ref{lm:discrete-sum}};
				\node[proofnode] (p34) at (82.86,-103.37) {Lemma~\ref{lm:fiber-integrals}};
				\node[proofnode] (p35) at (62.14,-95.77) {Lemma~\ref{cl:orb-sum}};
				\node[proofnode] (p36) at (82.86,-109.45) {Lemma~\ref{lm:far-state-data}};
				\node[proofnode] (p37) at (82.86,-115.53) {Lemma~\ref{cl:far-periods}};
				\node[proofnode] (p38) at (62.14,-112.49) {Lemma~\ref{lm:far-graph}};
				\node[proofnode] (p39) at (82.86,-121.61) {Lemma~\ref{lm:clock-evaluation}};
				\node[proofnode] (p40) at (82.86,-127.69) {Lemma~\ref{lm:independent-clocks}};
				\node[proofnode] (p41) at (82.86,-133.77) {Lemma~\ref{cl:elliptic-complete}};
				\node[proofnode] (p42) at (62.14,-127.69) {Lemma~\ref{cl:time-angular-output}};
				\node[proofnode] (p43) at (41.43,-111.73) {Lemma~\ref{cl:orb-time}};
				\node[proofnode] (p44) at (20.71,-67.65) {Lemma~\ref{est:return}};
				\node[proofnode] (p45) at (0.00,-36.86) {Theorem~\ref{th:main}};
				\draw[proofedge] (p45.east) -- ++(1mm,0) |- (p5.west);
				\draw[proofedge] (p45.east) -- ++(1mm,0) |- (p44.west);
				\draw[proofedge] (p5.east) -- ++(1mm,0) |- (p4.west);
				\draw[proofedge] (p4.east) -- ++(1mm,0) |- (p3.west);
				\draw[proofedge] (p3.east) -- ++(1mm,0) |- (p0.west);
				\draw[proofedge] (p3.east) -- ++(1mm,0) |- (p1.west);
				\draw[proofedge] (p3.east) -- ++(1mm,0) |- (p2.west);
				\draw[proofedge] (p44.east) -- ++(1mm,0) |- (p16.west);
				\draw[proofedge] (p44.east) -- ++(1mm,0) |- (p17.west);
				\draw[proofedge] (p44.east) -- ++(1mm,0) |- (p26.west);
				\draw[proofedge] (p44.east) -- ++(1mm,0) |- (p27.west);
				\draw[proofedge] (p44.east) -- ++(1mm,0) |- (p28.west);
				\draw[proofedge] (p44.east) -- ++(1mm,0) |- (p43.west);
				\draw[proofedge] (p16.east) -- ++(1mm,0) |- (p8.west);
				\draw[proofedge] (p16.east) -- ++(1mm,0) |- (p15.west);
				\draw[proofedge] (p8.east) -- ++(1mm,0) |- (p7.west);
				\draw[proofedge] (p7.east) -- ++(1mm,0) |- (p6.west);
				\draw[proofedge] (p15.east) -- ++(1mm,0) |- (p14.west);
				\draw[proofedge] (p14.east) -- ++(1mm,0) |- (p9.west);
				\draw[proofedge] (p14.east) -- ++(1mm,0) |- (p13.west);
				\draw[proofedge] (p13.east) -- ++(1mm,0) |- (p10.west);
				\draw[proofedge] (p13.east) -- ++(1mm,0) |- (p12.west);
				\draw[proofedge] (p12.east) -- ++(1mm,0) |- (p11.west);
				\draw[proofedge] (p26.east) -- ++(1mm,0) |- (p25.west);
				\draw[proofedge] (p25.east) -- ++(1mm,0) |- (p18.west);
				\draw[proofedge] (p25.east) -- ++(1mm,0) |- (p24.west);
				\draw[proofedge] (p24.east) -- ++(1mm,0) |- (p19.west);
				\draw[proofedge] (p24.east) -- ++(1mm,0) |- (p21.west);
				\draw[proofedge] (p24.east) -- ++(1mm,0) |- (p23.west);
				\draw[proofedge] (p21.east) -- ++(1mm,0) |- (p20.west);
				\draw[proofedge] (p23.east) -- ++(1mm,0) |- (p22.west);
				\draw[proofedge] (p43.east) -- ++(1mm,0) |- (p35.west);
				\draw[proofedge] (p43.east) -- ++(1mm,0) |- (p38.west);
				\draw[proofedge] (p43.east) -- ++(1mm,0) |- (p42.west);
				\draw[proofedge] (p35.east) -- ++(1mm,0) |- (p32.west);
				\draw[proofedge] (p35.east) -- ++(1mm,0) |- (p33.west);
				\draw[proofedge] (p35.east) -- ++(1mm,0) |- (p34.west);
				\draw[proofedge] (p32.east) -- ++(1mm,0) |- (p30.west);
				\draw[proofedge] (p32.east) -- ++(1mm,0) |- (p31.west);
				\draw[proofedge] (p30.east) -- ++(1mm,0) |- (p29.west);
				\draw[proofedge] (p38.east) -- ++(1mm,0) |- (p36.west);
				\draw[proofedge] (p38.east) -- ++(1mm,0) |- (p37.west);
				\draw[proofedge] (p42.east) -- ++(1mm,0) |- (p39.west);
				\draw[proofedge] (p42.east) -- ++(1mm,0) |- (p40.west);
				\draw[proofedge] (p42.east) -- ++(1mm,0) |- (p41.west);
	\end{tikzpicture}\end{minipage}\end{center}
	\Needspace{10\baselineskip}\setcounter{tocdepth}{2}
	\newpage
	{\small\setlength{\parskip}{0pt}\tableofcontents}
	\newpage


	\phantomsection\section*{Supplementary preliminaries}\addcontentsline{toc}{section}{Supplementary preliminaries}
	\paragraph{Notations.} Write $\log$ for the natural logarithm and $u^\top$ for the transpose of a vector or matrix $u$. Let $\mathbb C$ denote the complex numbers. For a finite set $S$, both $\#S$ and $|S|$ denote its cardinality. For real intervals and their finite unions, $|S|$ is their length. For vectors, $u\cdot v$ denotes the Euclidean inner product. For real $u$, let $\operatorname{sgn}(u)=[u>0]-[u<0]$.
	For a column vector $z\in\R^2$, let $z_i$ and $(z)_i$ denote its $i$th coordinate.
	Its maximum norm is $\left\lVert z\right\rVert_\infty=\max\{|z_1|,|z_2|\}$. For a real-valued function $f$ on a set $S$, let $\|f\|_\infty=\sup_{x\in S}|f(x)|$.
	Let $I_2=\left(\begin{smallmatrix}1&0\\0&1\end{smallmatrix}\right)$ denote the $2\times2$ identity matrix. For a real matrix $M$, set $\left\lVert M\right\rVert_\infty=\max_i\sum_j|M_{ij}|$.
	For an open set $U\subseteq\R^2$, a differentiable map $F=(F_1,F_2):U\to\R^2$, and $z\in U$, let $DF(z)$ denote its derivative at $z$. The standard basis of $\R^2$ consists of $(1,0)^\top$ followed by $(0,1)^\top$. In this basis, the matrix of $DF(z)$ is the \emph{Jacobian matrix}
	$
	\left(\frac{\partial F_i}{\partial z_j}(z)\right)_{1\le i,j\le2}.
	$
	For a function $f:A\to B$, the notation $f:A\xrightarrow{\sim} B$ means that every $b\in B$ has exactly one preimage in $A$. 	
	
	On a ball of configurations on which every pair distance exceeds $d>0$, the force in~\eqref{eq:motion} is locally Lipschitz. Indeed, for $z\ne0$ its kernel has derivative $\|z\|_2^{-3}I_2-3\|z\|_2^{-5}zz^\top$, of operator norm $2\|z\|_2^{-3}\le 2d^{-3}$ when $\|z\|_2\ge d$ (here $I_2$ is the identity). The first-order system in positions and velocities thus has a unique solution from each collision-free state by the local existence and uniqueness theorem.
	
	\hypertarget{integer-encoding}{}\paragraph{Encoding.}
	For $z\in\mathbb Z$, let $b$ be the binary representation of $|z|$ without leading zeros (use $0$ for zero), and let $k$ be its length. Encode $z$ as $[z<0]\,1^k0\,b$.
	
	We encode a quantified Boolean formula by writing each symbol before its operands, in their given order.
	Use the three-bit strings $000,001,010,011,100,101,110,111$ for
	$0,1,X,\neg,\land,\lor,\exists,\forall$, respectively.
	For $X_j$, $\exists X_j$ and $\forall X_j$, append the integer encoding of $j$ immediately after the three bits for $X$, $\exists$ or $\forall$.
	
	%
	
	\paragraph{Binary search.} We will use the following standard form of binary search. 
	\hypertarget{supp-integer-bisection}{For integers $l\le r$}, let $B:\{l,\ldots,r\}\to\{0,1\}$ be nondecreasing with $B(r)=1$. Integer bisection computes the first $k$ with $B(k)=1$.
	\begin{enumerate}
		\item $(a,b)\leftarrow(l,r)$.
		\item While $a<b$, set $k\leftarrow\lfloor(a+b)/2\rfloor$. If $B(k)=1$, set $b\leftarrow k$. Otherwise set $a\leftarrow k+1$.
		\item Return $a$.
	\end{enumerate}
	Each update retains the least such $k$. After $j$ tests, $b-a+1\le\lceil(r-l+1)/2^j\rceil$, so at most $\lceil\log_2(r-l+1)\rceil$ tests suffice.
	\paragraph{The final shift.}
	\begingroup
	\renewcommand{\theproofclaim}{\thetheorem(\alph{proofclaim})}
	\begin{proofclaim}\label{cl:lambda-computation}
    \hypertarget{claim-lambda-computation}{}
		Given a closed quantified boolean formula $\Phi$, there is an algorithm that computes $\lambda(\Phi)$ exactly in polynomial time.
	\end{proofclaim}
	
	Note that computing $\lambda(\Phi)$ is not completely trivial and rounding the term involving $\theta$ in the definition without enough precision can change the floor in~\eqref{eq:lambda}.
	
	\begin{claimproof}
		The algorithm computes $\lceil 2^{7n}(1+1/\theta)^2\rceil$. Subtracting this integer from $2^{14n}+2^{2n}$ gives $2^{14n}\lambda$ by the definition in~\eqref{eq:lambda}. The algorithm is defined as follows. 
		\begin{enumerate}
			\item Set $b\leftarrow 4\cdot2^{7n}$.
			\item For $j=7n-1,7n-2,\ldots,0$, set $k\leftarrow b-2^j$. If
			\begin{equation}\label{eq:lambda-search}
				2^{7n}k(12k+2^{7n+1})^2\le (6k^2+2^{7n}k+2^{14n})^2,
			\end{equation}
			set $b\leftarrow k$. Otherwise keep $b$.
			\item Return $(2^{14n}+2^{2n}-b)/2^{14n}$.
		\end{enumerate}
		For $t\ge\sqrt3$, put $f(t)=6(2-t)t^3-(t-1)^2$. Equation~\eqref{eq:block-parameter} gives $21/11<1+1/\theta<2$ and $f(1+1/\theta)=0$. Since
		\begin{equation}\label{eq:supp-lambda-monotone}
			f'(t)=6t^2(6-4t)-2(t-1)<0,
		\end{equation}
		for $z=k/2^{7n}\in[3,4]$ we have
		\[
		z\ge(1+1/\theta)^2\iff f(\sqrt z)\le0
		\iff (12z+2)\sqrt z\le6z^2+z+1.
		\]
		Squaring the positive sides and multiplying by $2^{28n}$ gives~\eqref{eq:lambda-search}.
		Initially $b-2^{7n}<2^{7n}(1+1/\theta)^2\le b$ since $3<(1+1/\theta)^2<4$.
		For \(j=7n-1,7n-2,\ldots,0\), the midpoint of \((b-2^{j+1},b]\) is \(k=b-2^j\). If \(2^{7n}(1+1/\theta)^2\le k\), set \(b=k\) to keep the lower half. Otherwise, keep the upper half with the same \(b\). After each update,
		\[
		b-2^j<2^{7n}(1+1/\theta)^2\le b.
		\]
		At $j=0$ this gives $b=\lceil 2^{7n}(1+1/\theta)^2\rceil$. By~\eqref{eq:lambda},
		\begin{equation}\label{eq:supp-lambda-integer}
			2^{14n}\lambda=\bigl\lfloor 2^{14n}+2^{2n}-2^{7n}(1+1/\theta)^2\bigr\rfloor=2^{14n}+2^{2n}-b.
		\end{equation}
		Dividing by $2^{14n}$ gives exactly the value returned in step~3.
		The $7n$ tests each use $O(1)$ additions and multiplications of $O(n)$-bit integers, giving $O(n^3)$ bit operations by schoolbook multiplication.
	\end{claimproof}
	\endgroup


	\appendix
	\section[Proof of Lemma~\ref*{est:grid}]{Proof of Lemma~\ref{est:grid}}\label{app:analysis}
	Subsections~\ref{app:encounter-blocks}, \ref{app:word}, \ref{app:sequence}, and~\ref{app:grid-proof} prove Lemmas~\ref{lm:letters}, \ref{lm:word}, \ref{lm:terminal}, and~\ref{cl:grid-integer-output}, respectively.
	Fix a closed quantified boolean formula $\Phi$ throughout and let $n=n(\Phi)$ as in \review{the section \hyperref[sec:reduction]{The Reduction}}. As in that section, we omit the argument $\Phi$ after defining each quantity for simplicity.
	
	\subsection[Proof of Lemma~\ref*{lm:letters}]{Proof of Lemma~\ref{lm:letters}}\label{app:encounter-blocks}
	
	Before we state the lemma, we define some transformations of the two-dimensional plane. Since the transformation is quite complex, we define it in several steps. 
	As an abbreviation, the two binary letters, as follows, represent the matrices
	\begin{subequations}\label{eq:word-generators}
		\begin{equation}
			[\mathtt{0}]=\begin{pmatrix}1&1/6\\0&1\end{pmatrix}.
		\end{equation}
		The other bit gives
		\begin{equation}
			[\mathtt{1}]=\begin{pmatrix}1&0\\-1/6&1\end{pmatrix}.
		\end{equation}
	\end{subequations}
	For $y>0$, the following transformation $\Tblock{y}$ applies the following five transformations to $z=(a,b)^\top$ in order.
	\begin{subequations}\label{eq:block-steps}
		\begin{equation}
			\Tblock{y}^{(1)}(z)=z+(1-1/\sqrt{1+y})(1,1)^\top, \quad  z\in\R^2.
		\end{equation}
		The first encounter changes the second coordinate.
		\begin{equation}
			\Tblock{y}^{(2)}(z)=(a,\,b+1/a)^\top, \quad  z\in[-8,8]^2,\quad |a|\ge1/4.
		\end{equation}
		The middle translation is
		\begin{equation}
			\Tblock{y}^{(3)}(z)=z+(\sqrt{1+y}-2+2/\sqrt{1+y})(1,1)^\top, \quad  z\in\R^2.
		\end{equation}
		The next encounter changes the first coordinate.
		\begin{equation}
			\Tblock{y}^{(4)}(z)=(a-1/b,\,b)^\top, \quad  z\in[-8,8]^2,\quad |b|\ge1/4.
		\end{equation}
		The final translation is
		\begin{equation}
			\Tblock{y}^{(5)}(z)=z+(1-1/\sqrt{1+y})(1,1)^\top, \quad  z\in\R^2.
		\end{equation}
	\end{subequations}
	The three translations in~\eqref{eq:block-steps} sum to $\sqrt{1+y}(1,1)^\top$. Thus, for $z=(a,b)^\top$ in the domain of $\Tblock{y}$,
	\begin{subequations}\label{eq:single-block-coordinates}
		\begin{equation}
			\Tblock{y}(z)_2=b+\sqrt{1+y}+\frac{1}{a+1-1/\sqrt{1+y}}.
		\end{equation}
		The fourth step precedes the last translation, so
		\begin{equation}
			\Tblock{y}(z)_1=a+\sqrt{1+y}-\frac{1}{\Tblock{y}(z)_2-1+1/\sqrt{1+y}}.
		\end{equation}
	\end{subequations}
	Define $\Ttwo{y}=\Tblock{y}\circ\Tblock{1/y}$ and let $s_y=\Tblock{1/y}(z)$ as given by~\eqref{eq:single-block-coordinates}. Since $\Ttwo{y}(z)=\Tblock{y}(s_y)$,
	\begin{equation*}
		\Ttwo{y}(z)_2=(s_y)_2+\sqrt{1+y}+\frac1{(s_y)_1+1-1/\sqrt{1+y}}.
	\end{equation*}
	For the first coordinate, with the same $s_y=\Tblock{1/y}(z)$,
	\begin{equation}\label{eq:two-block}
		\Ttwo{y}(z)_1=(s_y)_1+\sqrt{1+y}-\frac1{\Ttwo{y}(z)_2-1+1/\sqrt{1+y}}.
	\end{equation}
	The domain in~\eqref{eq:two-block} consists of the inputs $(a,b)^\top$ for which $\Tblock{1/y}$ is defined and its output lies in the domain of $\Tblock{y}$.
	
	Before the lemma, we first briefly explain why $\theta$ stated in  \eqref{eq:block-parameter} is indeed unique. 
	\paragraph{Uniqueness of $\theta$ in \eqref{eq:block-parameter}.} Equation~\eqref{eq:block-parameter} is equivalent to $(\theta-1)(\theta+1)^3/\theta^2=1/6$, and
	\begin{subequations}\label{eq:block-unique}
		\begin{equation}
			\frac{d}{dx}\frac{(x-1)(x+1)^3}{x^2}=2(x+1)(1+x^{-3})>0\quad(x>0).
		\end{equation}
		At the two endpoints \(x=1\) and \(x=11/10\), $1/6$ lies strictly between the values of $(x-1)(x+1)^3/x^2$:
		\begin{equation}
			0<1/6<(1/10)(21/10)^3/(11/10)^2=9261/12100.
		\end{equation}
	\end{subequations}
	Equation~\eqref{eq:block-unique} and the value $0$ at $x=1$ give existence and uniqueness.
	\begin{lemma}\label{lm:letters}
		For each $y\in\{\theta,1/\theta\}$, the following holds. 
		\begin{enumerate}
			\item $
			\Tblock{y}\bigl((-1,1)^\top\bigr)
			=\Ttwo{y}\bigl((-1,1)^\top\bigr)
			=(-1,1)^\top.
			$

			\item
			$
			\max_{1\le j\le5}
			\left\|
			\bigl(\Tblock{y}^{(j)}\circ\cdots\circ\Tblock{y}^{(1)}\bigr)
			\bigl((-1,1)^\top\bigr)
			\right\|_\infty<\frac43,
			$
			\item 
			$
			\left|\left(\Tblock{y}^{(1)}\bigl((-1,1)^\top\bigr)\right)_1\right|
			=
			\left|\left(
			\bigl(\Tblock{y}^{(3)}\circ\Tblock{y}^{(2)}\circ\Tblock{y}^{(1)}\bigr)
			\bigl((-1,1)^\top\bigr)
			\right)_2\right|
			=\frac{1}{\sqrt{1+y}}.
			$

			\item In the standard basis,
			$
			D\Ttwo{y}\bigl((-1,1)^\top\bigr)
			=I_2+(1+1/y)^2(y,1)^\top(1,-y)$.
			\item  In the (ordered) basis $((1,\theta)^\top,(\theta,1)^\top)$,
			$
			D\Ttwo{y}\bigl((-1,1)^\top\bigr)
			=
			\begin{cases}
				\begin{pmatrix}1&1/6\\0&1\end{pmatrix}, & y=1/\theta,\\[6pt]
				\begin{pmatrix}1&0\\-1/6&1\end{pmatrix}, & y=\theta.
			\end{cases}
			$
		\end{enumerate}
	\end{lemma}

	\begin{proof}
		Define $t=(1+y)^{-1/2}$. We prove below the five properties of the lemma. 
		\begin{enumerate}
			\item Starting from $(-1,1)^\top$, apply the five transformations in
			\eqref{eq:block-steps} in order. Starting from $(-1,1)^\top$, each successive arrow applies the next
			transformation in~\eqref{eq:block-steps}, in order from
			$\Tblock{y}^{(1)}$ to $\Tblock{y}^{(5)}$:
			\begin{equation}\label{eq:supp-five-states}
				\begin{aligned}
					(-1,1)^\top
					&\longmapsto(-t,2-t)^\top
					\longmapsto(-t,2-t-1/t)^\top\\
					&\longmapsto(t+1/t-2,t)^\top
					\longmapsto(t-2,t)^\top
					\longmapsto(-1,1)^\top.
				\end{aligned}
			\end{equation}
			Thus, $\Tblock{y}$ fixes $(-1,1)^\top$. The same calculation applies to
			$\Tblock{1/y}$. Since it holds that  $\Ttwo{y}=\Tblock{y}\circ\Tblock{1/y}$, we have
			\[
			\Tblock{y}\bigl((-1,1)^\top\bigr)
			=\Ttwo{y}\bigl((-1,1)^\top\bigr)
			=(-1,1)^\top.
			\]
			
			\item Since $10/11<y<11/10$ we have
			$2/3<\sqrt{10/21}<t<\sqrt{11/21}<3/4$. Hence,
			\begin{equation}\label{eq:block-state-size}
				0<t+1/t-2=(1-t)^2/t<1/6<t<1<2-t<4/3.
			\end{equation}
			Among the five states $z$ in~\eqref{eq:supp-five-states}, the largest
			value of $|(z)_i|$ for $i\in\{1,2\}$ is $2-t$, attained by the second
			coordinate of $(-t,2-t)^\top$. Therefore, 
			\[
			\max_{1\le j\le5}
			\left\|
			\bigl(\Tblock{y}^{(j)}\circ\cdots\circ\Tblock{y}^{(1)}\bigr)
			\bigl((-1,1)^\top\bigr)
			\right\|_\infty=2-t<\frac43.
			\]
			All these states lie in the interior of $[-8,8]^2$, and the coordinates inverted in steps two and four are $-t$ and $t$ with $t>2/3$, so every step is applied in the interior of its domain.
			
			\item In~\eqref{eq:supp-five-states}, the first coordinate after step one
			is $-t$, and the second coordinate after step three is $t$. Thus, 
			\[
			\left|\left(\Tblock{y}^{(1)}\bigl((-1,1)^\top\bigr)\right)_1\right|
			=
			\left|\left(
			\bigl(\Tblock{y}^{(3)}\circ\Tblock{y}^{(2)}\circ\Tblock{y}^{(1)}\bigr)
			\bigl((-1,1)^\top\bigr)
			\right)_2\right|
			=t=\frac{1}{\sqrt{1+y}}.
			\]
			
			\item Evaluate all derivatives at $(-1,1)^\top$. Since $t^{-2}=1+y$,
			the chain rule in the standard basis gives
			\begin{equation}\label{eq:supp-block-derivative}
				D\Tblock{y}
				=\begin{pmatrix}1&1+y\\0&1\end{pmatrix}
				\begin{pmatrix}1&0\\-(1+y)&1\end{pmatrix}
				=\begin{pmatrix}1-(1+y)^2&1+y\\-(1+y)&1\end{pmatrix}.
			\end{equation}
			Since $1/y\in\{\theta,1/\theta\}$, we have
			$\Tblock{1/y}\bigl((-1,1)^\top\bigr)=(-1,1)^\top$. Applying
			\eqref{eq:supp-block-derivative} at parameters $1/y$ and $y$ gives
			\begin{equation}\label{eq:supp-block-product}
				D\Ttwo{y}=D\Tblock{y}\,D\Tblock{1/y}
				=I_2+(1+1/y)^2(y,1)^\top(1,-y).
			\end{equation}
			
			\item For $e=(1,\theta)^\top$ and $f=(\theta,1)^\top$,
			$\det[e\ f]=1-\theta^2\ne0$. Since
			$(1,-\theta)[e\ f]=(1-\theta^2,0)$ and
			$(1,-1/\theta)[e\ f]=(0,\theta-1/\theta)$,
			substituting $(1+1/\theta)^2(\theta^2-1)=1/6$
			from~\eqref{eq:block-parameter} into~\eqref{eq:supp-block-product} gives
			\begin{subequations}\label{eq:supp-block-basis}
				\begin{align}
					D\Ttwo{1/\theta}[e\ f]
					&=[e\ \ f+e/6]
					=[e\ f]\begin{pmatrix}1&1/6\\0&1\end{pmatrix},\\
					D\Ttwo{\theta}[e\ f]
					&=[e-f/6\ \ f]
					=[e\ f]\begin{pmatrix}1&0\\-1/6&1\end{pmatrix}.
				\end{align}
			\end{subequations}
			In the ordered basis $(e,f)$, the matrix of
			$D\Ttwo{1/\theta}\bigl((-1,1)^\top\bigr)$ is
			$\left(\begin{smallmatrix}1&1/6\\0&1\end{smallmatrix}\right)$,
			and the matrix of $D\Ttwo{\theta}\bigl((-1,1)^\top\bigr)$ is
			$\left(\begin{smallmatrix}1&0\\-1/6&1\end{smallmatrix}\right)$.
		\end{enumerate}
		The proof follows. 
	\end{proof}

	\subsection[Proof of Lemma~\ref*{lm:word}]{Proof of Lemma~\ref{lm:word}}\label{app:word}
	
	Before the next lemma, we define more operators. 
	\begin{definition}\label{def:interval}
		For a binary word $b_1\cdots b_m$ of length $m\ge1$ and $1\le i\le j\le m$, define
		\[
		T_{[i,j]}=\Ttwo{\theta^{2b_j-1}}\circ\cdots\circ\Ttwo{\theta^{2b_i-1}}.
		\]
	\end{definition}
	
	We will use each bit $b_i$ to specify the transformation $\Ttwo{\theta^{2b_i-1}}$.
	Applying these transformations in order, from $b_1$ to $b_m$, gives
	the map $T_{[1,m]}$ we consider next. We will choose the word $b_1\cdots b_m$ so that
	$D T_{[1,m]}\bigl((-1,1)^\top\bigr)$ determines the truth value of $\Phi$.
	
	We use the following basic operation and some of its properties. 
	
	\paragraph{NAND gates}
	For bits $a,b$, the NAND gate (or, operation) is defined by $a\uparrow b=1-ab$. The constants $1=a\uparrow(a\uparrow a)$ and $0=1\uparrow1$ require three shared NAND gates. For input bits $a,b,c$, define $p=a\uparrow b$, $t=(a\uparrow p)\uparrow(b\uparrow p)$ and $q=t\uparrow c$. Since $t=(a+b)\bmod2$ and $ab\cdot tc=0$, we have
	\begin{equation}\label{eq:nand-full-adder}
		a+b+c=\big((t\uparrow q)\uparrow(c\uparrow q)\big)+2(p\uparrow q).
	\end{equation}
	For bits $u,v,c$, four NAND gates select one input:
	\begin{equation}\label{eq:nand-select}
		cu+(1-c)v=(u\uparrow c)\uparrow\big(v\uparrow(c\uparrow c)\big).
	\end{equation}
	A NAND circuit is a list of input bits followed by gates $u_k=u_i\uparrow u_j$ with $i,j<k$ and designated output wires. Its size is its number of gates. Let $d\ge1$ and $0\le x,y<2^d$ be integers.
	\begin{technicallemma}\label{lm:bit-arithmetic}
		For every integer $d\ge1$, let $x,y\in\{0,\ldots,2^d-1\}$ be given
		in $d$-bit binary representation. There are NAND circuits computing
		each of $x+y$, $(x-y)\bmod 2^d$, and $[x\ge y]$ with $O(d)$ gates,
		and each of $xy$, $\lfloor\sqrt{x}\rfloor$, and $\lfloor x/y\rfloor$
		with $O(d^2)$ gates, assuming $y>0$ for division.
		Each circuit can be constructed from $d$ in time polynomial in $d$.
	\end{technicallemma}
	\begin{proof}
		Use the standard constructions of
		\cite[Chs.~1--2, 4--6]{ercegovac-lang}. Addition and subtraction use
		$O(d)$ gates, and the final borrow in $x-y$ determines $[x\ge y]$.
		Multiplication, division, and integer square root each use $O(d)$
		stages of $O(d)$ gates. Writing out these stages takes polynomial time
		in $d$, and replacing each elementary Boolean gate by a constant-size
		NAND circuit preserves the bounds~\cite[Fig.~20.2]{stallings}.
	\end{proof}
	For a word $U$ over $\{\mathtt{0},\mathtt{1},\mathtt{0}^{-1},\mathtt{1}^{-1}\}$,
	define $[U]$ by replacing each letter with its corresponding matrix and multiplying
	from left to right. Equation~\eqref{eq:word-generators} gives the first
	two matrices below; their inverses give the last two:
	\[
	\mathtt{0}\mapsto\begin{pmatrix}1&1/6\\0&1\end{pmatrix},\qquad
	\mathtt{1}\mapsto\begin{pmatrix}1&0\\-1/6&1\end{pmatrix},\qquad
	\mathtt{0}^{-1}\mapsto\begin{pmatrix}1&-1/6\\0&1\end{pmatrix},\qquad
	\mathtt{1}^{-1}\mapsto\begin{pmatrix}1&0\\1/6&1\end{pmatrix}.
	\]
	For the empty word, the product is $I_2$.
	\begin{lemma}\label{lm:word}
		Given a closed formula $\Phi$ with $n=n(\Phi)$,
		in deterministic polynomial time one can compute a number $1\le m(\Phi)\le192\cdot23^{(n-3)/6}<2^n$, a bit $b_i(\Phi)$ for each $1\le i\le m$ given in binary, and a NAND circuit with $O(n^2)$ gates that outputs $b_i$ on each such $i$ such that the following holds. 
		\begin{itemize}
			\item Let $L_j=b_{m+1-j}$ for $1\le j\le m$. Then, $[L_1\cdots L_m]=[\mathtt{0}^{V(\Phi)}]$ and for every prefix $U$ of $L_1\cdots L_m$ it holds that
			\begin{equation}\label{eq:encoded-prefix}
				\max\{\|[U]\|_\infty,\|[U]^{-1}\|_\infty\}\le17\cdot10^{(n-3)/12}.
			\end{equation}
			\item $\big\|DT_{[i,j]}\bigl((-1,1)^\top\bigr)\big\|_\infty\le 2^n$ for all integers $1\le i\le j\le m$.
			\item $
			DT_{[1,m]}\bigl((-1,1)^\top\bigr)
			=
			\begin{cases}
				\operatorname{diag}(1,1), & V(\Phi)=0,\\
				D\Ttwo{1/\theta}\bigl((-1,1)^\top\bigr), & V(\Phi)=1.
			\end{cases}
			$
		\end{itemize}
	\end{lemma}
	\begin{proof}
		In this proof, a word $X$ is a finite sequence of symbols chosen from
		$
		\mathtt{0}, \mathtt{1},\mathtt{0}^{-1},
		\mathtt{1}^{-1}, I_2.
		$
		Each symbol occupies one position in the sequence. The first four
		represent the matrices in~\eqref{eq:word-generators} and their inverses,
		respectively. The fifth represents the $2\times2$ identity matrix.
		Thus, the symbol $I_2$ counts as one letter and represents the identity matrix,
		so $[I_2]=I_2$.
		To form $X^{-1}$, read $X$ from right to left and replace each symbol
		according to the following rule:
		\[
		\mathtt{0}\mapsto\mathtt{0}^{-1},\qquad
		\mathtt{0}^{-1}\mapsto\mathtt{0},\qquad
		\mathtt{1}\mapsto\mathtt{1}^{-1},\qquad
		\mathtt{1}^{-1}\mapsto\mathtt{1},\qquad
		I_2\mapsto I_2.
		\]
		Juxtaposition of words means concatenation, and $|X|$ denotes the number of symbols of a word $X$. For every integer $k\ge1$,
		$X^k$ consists of $k$ consecutive copies of $X$, and $X^{-k}$ consists
		of $k$ consecutive copies of $X^{-1}$. The word $X^0$ is empty.
		In the formulas for $A$, $B$, and $C$ below, $L$ denotes the word
		consisting of the single symbol $\mathtt{1}$.
		For $X,Y\in\{\mathtt{0},\mathtt{1},\mathtt{0}^{-1},\mathtt{1}^{-1},I_2\}^{*}$, define
		\begin{equation*}
			A(X)=L^{-1}X^{-8}L^3X^3.
		\end{equation*}
		and
		\begin{equation*}
			B(Y)=L^{-2}Y^{-3}L^6Y.
		\end{equation*}
		The conjunction word is
		\begin{equation*}
			C(X,Y)=A(X)L^{-2}B(Y)L^{-2}A(X)^{-1}L^4B(Y)^{-1}.
		\end{equation*}
		Fix $x,y\in\{0,1\}$ with $[X]=[\mathtt{0}^x]$ and $[Y]=[\mathtt{0}^y]$.
		\begin{proofclaim}\label{cl:word-and}$[C(X,Y)]=[\mathtt{0}^{xy}]$.\end{proofclaim}
		\begin{claimproof}
			Define $P=[A(X)L^{-2}]$ and $Q=[B(Y)L^{-4}]$. Cancelling powers of $L$ gives
			\begin{equation}\label{eq:supp-gate-commutator}
				PQP^{-1}Q^{-1}=[A(X)L^{-2}B(Y)L^{-2}A(X)^{-1}L^4B(Y)^{-1}]=[C(X,Y)].
			\end{equation}
			By~\eqref{eq:word-generators}, $P=\bigl(\begin{smallmatrix}3/2&-1/2\\0&2/3\end{smallmatrix}\bigr)^x$ and $Q=\bigl(\begin{smallmatrix}4/3&-1/4\\0&3/4\end{smallmatrix}\bigr)^y$. For $xy=0$ one has $PQ=QP$. For $x=y=1$,
			\begin{equation}\label{eq:supp-gate-one}
				PQ=\begin{pmatrix}2&-3/4\\0&1/2\end{pmatrix}
				=[\mathtt{0}]\begin{pmatrix}2&-5/6\\0&1/2\end{pmatrix}=[\mathtt{0}]QP .
			\end{equation}
			In both cases~\eqref{eq:supp-gate-commutator} gives $[C(X,Y)]=[\mathtt{0}^{xy}]$.
		\end{claimproof}
		Set $N(X)=\mathtt{0}X^{-1}$ and $O(X,Y)=XYC(X,Y)^{-1}$. Claim~\ref{cl:word-and} gives
		\begin{subequations}\label{eq:word-other-gates}
			\begin{equation}
				[N(X)]=[\mathtt{0}][\mathtt{0}^{-x}]=[\mathtt{0}^{1-x}].
			\end{equation}
			For disjunction,
			\begin{equation}
				[O(X,Y)]=[\mathtt{0}^{x+y-xy}]=[\mathtt{0}^{\max(x,y)}].
			\end{equation}
		\end{subequations}
		For every assignment $\sigma:\mathbb N\to\{0,1\}$, set $W_\sigma(0)=I_2$, $W_\sigma(1)=\mathtt{0}$, and
		$W_\sigma(X_j)=W_\sigma(\sigma(j))$ for each $j\in\mathbb N$.
		For every quantified Boolean formula $\psi$, set
		$W_\sigma(\neg\psi)=N(W_\sigma(\psi))$. For quantified Boolean formulas $\psi,\chi$, take $X=W_\sigma(\psi)$ and $Y=W_\sigma(\chi)$. Then
		\begin{equation}\label{eq:word-binary-rules}
			\big(W_\sigma(\psi\land\chi),W_\sigma(\psi\lor\chi)\big)=(C(X,Y),O(X,Y)).
		\end{equation}
		For $j\in\mathbb N$ and a quantified Boolean formula $\psi$, set
		$X=W_{\sigma[j\mapsto0]}(\psi)$ and $Y=W_{\sigma[j\mapsto1]}(\psi)$. Set
		\begin{equation}\label{eq:word-quantifier-rules}
			\big(W_\sigma(\forall X_j\,\psi),W_\sigma(\exists X_j\,\psi)\big)=(C(X,Y),O(X,Y)).
		\end{equation}
		By Claim~\ref{cl:word-and}, \eqref{eq:word-other-gates} and~\eqref{eq:qbf}, structural induction gives
		\begin{equation}\label{eq:word-value}
			[W_\sigma(\varphi)]=[\mathtt{0}^{V_\sigma(\varphi)}].
		\end{equation}
		For $\ell\in\{\mathtt{0},\mathtt{1}\}$ let $\bar\ell$ be the opposite letter (if $\ell = \mathtt{0}$ then $\bar\ell = \mathtt{1}$ and vice versa). Each arrow below replaces the symbol on its left by the sequence of
		$64$ bits on its right. For each replacement below, the product of the matrices assigned
		by~\eqref{eq:word-generators} to the $64$ bits on the right equals
		the matrix assigned to the symbol on the left. Since $I_2$
		is its own inverse, we use the displayed replacement for $I_2$
		whether it occurs in $X$ or in $X^{-1}$.
		\begin{subequations}\label{eq:positive-literals}
			\begin{equation}
				I_2\longmapsto \mathtt{0}^8\mathtt{1}^{12}\mathtt{0}^{12}\mathtt{1}^8\mathtt{0}^{12}\mathtt{1}^{12}.
			\end{equation}
			Replace $\ell$ by
			\begin{equation}
				\ell\longmapsto \ell^{10}\bar\ell^{12}\ell^9\bar\ell^{12}\ell^9\bar\ell^{12}.
			\end{equation}
			and replace
			\begin{equation}
				\ell^{-1}\longmapsto \ell^2\bar\ell^4 \ell^9\bar\ell^{12}\ell^9\bar\ell^{10}\ell^{12}\bar\ell^6.
			\end{equation}
		\end{subequations}
		For column vectors $u,v\in\mathbb Q^2$ and $t\in\mathbb Z$, equation~\eqref{eq:word-generators} gives
		\begin{subequations}\label{eq:prefix-columns}
			\begin{equation}
				(u,v)[\mathtt{0}^t]=(u,v+tu/6).
			\end{equation}
			Similarly, for $\mathtt{1}$ we have
			\begin{equation}
				(u,v)[\mathtt{1}^t]=(u-tv/6,v).
			\end{equation}
		\end{subequations}
		Take $\ell=\mathtt{0}$. For the replacements of $I_2,\mathtt{0},\mathtt{0}^{-1}$,
		respectively, set $(e,t)=(0,12),(1,12),(-1,6)$. Each word ends in
		$\mathtt{1}^t$. By~\eqref{eq:prefix-columns}, the first $64-t$ bits
		and the final $t$ bits give the two matrix factors below, whose product
		is $[\mathtt{0}^e]$.
		\begin{equation}\label{eq:literal-last-run}
			\begin{pmatrix}1+te/36&e/6\\t/6&1\end{pmatrix}
			\begin{pmatrix}1&0\\-t/6&1\end{pmatrix}
			=\begin{pmatrix}1&e/6\\0&1\end{pmatrix}=[\mathtt0^e].
		\end{equation}
		Conjugation by $\bigl(\begin{smallmatrix}0&-1\\1&0\end{smallmatrix}\bigr)$ exchanges the generators, so~\eqref{eq:literal-last-run} also gives $[\mathtt1^e]$ when $\ell=\mathtt1$. Each word has length $64$.
		
		Let $r=|\varphi|$ and let $s(\varphi)$ be the number of symbols in $W_\sigma(\varphi)$ before
		the substitutions in~\eqref{eq:positive-literals}, counting each occurrence once. The count is independent of the assignment and orientation.
		\begin{proofclaim}\label{cl:word-length}$s(\varphi)+2\le3\cdot23^{(r-3)/6}$.\end{proofclaim}
		\begin{claimproof}
			If $\varphi$ is $0$, $1$, or a variable $X_j$, then $s(\varphi)=1$ and $|\varphi|\ge3$. For negation, $s(\neg\psi)+2=s(\psi)+3\le\sqrt{23}(s(\psi)+2)$ and $r=|\psi|+3$. Counting occurrences in the gate words gives
			\begin{subequations}\label{eq:word-slot-count}
				\begin{equation}
					|C(X,Y)|=22|X|+8|Y|+32.
				\end{equation}
				Since $O(X,Y)=XYC(X,Y)^{-1}$,
				\begin{equation}
					|O(X,Y)|=23|X|+9|Y|+32.
				\end{equation}
			\end{subequations}
			If $\varphi=\psi\land\chi$ or $\varphi=\psi\lor\chi$, let
			$a=23^{(|\psi|-3)/6}$ and $b=23^{(|\chi|-3)/6}$. By induction,
			\[
			s(\varphi)+2\le34+23(3a-2)+9(3b-2)=3(23a+9b-10)\le3\cdot23ab=3\cdot23^{(r-3)/6},
			\]
			because $23ab-23a-9b+10=(23a-9)(b-1)+1\ge0$. If $\varphi=\forall X_j\,\psi$ or $\varphi=\exists X_j\,\psi$, let
			$a=23^{(|\psi|-3)/6}$. Both assignments $X_j=0$ and $X_j=1$ use the
			same subformula $\psi$. Adding the quantifier and its variable index
			gives $r=|\varphi|\ge|\psi|+7$. By~\eqref{eq:word-slot-count},
			\begin{equation}\label{eq:word-quantifier-length}
				s(\varphi)+2\le32(3a-2)+34=3(32a-10)\le3\cdot23^{7/6}a\le3\cdot23^{(r-3)/6},
			\end{equation}
			using the fact $32^6<23^7$.
		\end{claimproof}
		By Claim~\ref{cl:word-length} the word $L_1\cdots L_m$ obtained from $W_\sigma(\Phi)$, with $\sigma(j)=0$ for all $j$, by~\eqref{eq:positive-literals} has length $m=64s(\Phi)\le192\cdot23^{(n-3)/6}<2^{8+5n/6}<2^n$. For $1\le i\le m$ set $b_i=[L_{m+1-i}=\mathtt{1}]$. Compute $s(\varphi)$ for every subformula $\varphi$ of $\Phi$ from $s(0)=s(1)=s(X_j)=1$, $s(\neg\psi)=s(\psi)+1$ and~\eqref{eq:word-slot-count} applied to~\eqref{eq:word-binary-rules} and~\eqref{eq:word-quantifier-rules}.
		The NAND circuit for $i\mapsto b_i$ finds the letter at position $m+1-i$ of $L_1\cdots L_m$ as follows. Each of $N(X)$, $C(X,Y)$, $O(X,Y)$ is a concatenation $S_1^{\epsilon_1}\cdots S_k^{\epsilon_k}$ of $k\le64$ factors with $\epsilon_h\in\{-1,1\}$, each $S_h$ a single symbol or one of $X,Y$. Let $d_h$ be the length of $S_h$ after~\eqref{eq:positive-literals}. For an integer $1\le t\le\sum_{h=1}^kd_h$, set $j=\min\{g\in\{1,\ldots,k\}:t\le\sum_{h=1}^gd_h\}$. Position $t$ of the concatenation is position $t-\sum_{h<j}d_h$ of $S_j^{\epsilon_j}$, and
		\begin{equation}\label{eq:word-address}
			1\le t-\sum_{h<j}d_h\le d_j .
		\end{equation}
		Each node of the syntax tree of $\Phi$ carries a bit $a$, a position $t$ and a sign in $\{-1,1\}$; the root has $a=1$, $t=m+1-i$ and sign $1$. Here $a=1$ exactly when letter $m+1-i$ of $L_1\cdots L_m$ lies in a factor standing for a word of this node or its inverse, and $t$ is then its position in that factor. At a node of sign $-1$ the word is $(S_1^{\epsilon_1}\cdots S_k^{\epsilon_k})^{-1}$; there $S_g,\epsilon_g,d_g$ below denote $S_{k+1-g},-\epsilon_{k+1-g},d_{k+1-g}$.
		For a node with bit $a$, the child whose words are the factors $S_j$, $j\in J\subseteq\{1,\ldots,k\}$, has bit
		\begin{equation}\label{eq:active-child-slot}
			a\land\bigvee_{j\in J}\left[\sum_{h=1}^{j-1}d_h<t\le\sum_{h=1}^j d_h\right].
		\end{equation}
		For a node with bit $a$ and bits $c_1,\ldots,c_k$, the bit $a\land c_j$, with $j$ as in~\eqref{eq:word-address}, equals
		\begin{equation}\label{eq:word-bit-selector}
			\bigvee_{j=1}^k\left(a\land\left[\sum_{h<j}d_h<t\le\sum_{h\le j}d_h\right]\land c_j\right).
		\end{equation}
		For $0\le b<\lceil\log_2(m+1)\rceil$, binary digit $b$ of the position $t$ of the child with factors $J$ is~\eqref{eq:word-bit-selector} with
		\[
		c_j=[j\in J]\left(\left\lfloor\frac{t-\sum_{h<j}d_h}{2^b}\right\rfloor\bmod2\right).
		\]
		The child has sign $-1$ if and only if~\eqref{eq:word-bit-selector} with $c_j=[j\in J][\epsilon_j=-1]$ equals $1$. The value of a leaf $X_h$ is~\eqref{eq:word-bit-selector} at its nearest ancestor $\forall X_h$ or $\exists X_h$, with $c_j=[S_j=Y]$ in~\eqref{eq:word-quantifier-rules}. Index $a$, $t$, $d_h$ by the node $v$, with root $v_0$, and let $J_v$ be the set of $j$ for which $S_j$ is a single symbol at $v$. For a leaf $v$ with value $x$, the concatenation is $W_\sigma(x)$, so $k=1$, $d_{v,1}=64$ and $J_v=\{1\}$. By~\eqref{eq:active-child-slot},
		\begin{equation}\label{eq:active-literal-count}
			\sum_v a_v\sum_{j\in J_v}\left[\sum_{h<j}d_{v,h}<t_v\le\sum_{h\le j}d_{v,h}\right]
			=\sum_v a_v-\sum_{v\ne v_0}a_v=a_{v_0}=1 .
		\end{equation}
		For $j\in J_v$ let $c_{v,j}=1$ if $\sum_{h<j}d_{v,h}<t_v\le\sum_{h\le j}d_{v,h}$ and letter $t_v-\sum_{h<j}d_{v,h}$ of the $64$ letters assigned by~\eqref{eq:positive-literals} to $S_j^{\epsilon_j}$ at $v$ is $\mathtt1$; otherwise $c_{v,j}=0$. By~\eqref{eq:active-literal-count}, $b_i=\bigvee_v\bigvee_{j\in J_v}(a_v\land c_{v,j})$. With $O(|\Phi|)$ nodes, $k\le23+9+32$ factors per node and, by Lemma~\ref{lm:bit-arithmetic}, $O(\lceil\log_2(m+1)\rceil)$ gates per factor, the number of gates is
		\begin{equation}\label{eq:word-index-size}
			O(|\Phi|)\,(23+9+32)\,O(\lceil\log_2(m+1)\rceil)=O(n^2).
		\end{equation}
		Each sum $\sum_{h<j}d_h$ requires at most $63$ additions of $O(n)$-bit integers, so the circuit is constructed in time polynomial in $n$.
		
		Let $U$ be a prefix of $L_1\cdots L_m$. For a rational $2\times2$ matrix $M$, use $\|M\|_{\rm F}^2=\sum_{i,j}M_{ij}^2$.
		\begin{proofclaim}\label{cl:encoded-subword}$\max\{\|[U]\|_\infty,\|[U]^{-1}\|_\infty\}\le17\cdot10^{(n-3)/12}$.\end{proofclaim}
		\begin{claimproof}
			For $(x,y)\in\{0,1\}^2$ put $(X,Y)=(\mathtt0^x,\mathtt0^y)$ in each of $N(X)^{\pm1}$, $C(X,Y)^{\pm1}$, $O(X,Y)^{\pm1}$ and replace every symbol outside the factors $X^{\pm1},Y^{\pm1}$ by~\eqref{eq:positive-literals}. Write the result as $L_1^{t_1}\cdots L_s^{t_s}$, where each $L_h^{t_h}$ is either one factor $X^{\pm1}$ or $Y^{\pm1}$, or a maximal block of equal letters inside one replacement. Set $M_0=I_2$ and
			\begin{equation}\label{eq:oriented-run-prefix}
				M_h=[L_1^{t_1}\cdots L_h^{t_h}]=M_{h-1}[L_h^{t_h}]
				\quad(1\le h\le s).
			\end{equation}
			For a block $L_h^{t_h}=L^d$ inside a replacement, $d\in\mathbb Z_{>0}$, set $M=M_{h-1}$. By~\eqref{eq:prefix-columns}, $t\mapsto M[L^t]$ is affine, so convexity of $\|\cdot\|_{\rm F}^2$ gives, for each $t\in\{0,\ldots,d\}$,
			\begin{equation}\label{eq:supp-run-convex}
				\|M[L^t]\|_{\rm F}^2=\|(1-t/d)M+(t/d)M[L^d]\|_{\rm F}^2
				\le\max\{\|M\|_{\rm F}^2,\|M[L^d]\|_{\rm F}^2\}.
			\end{equation}
			For each $A\in\{N,C,O\}$, take the maximum over $A^{\pm1}$, all $(x,y)\in\{0,1\}^2$, and all $h$ for which $L_h^{t_h}$ is a factor $X^{\pm1}$ or $Y^{\pm1}$. Computing the finitely many $M_h$ by~\eqref{eq:prefix-columns} and~\eqref{eq:oriented-run-prefix} gives
			\[
			\left(\max_h\|M_{h-1}\|_{\rm F}^2\right)_{A=N,C,O}
			=\left(\frac{73}{36},\frac{6121}{648},\frac{10973}{1296}\right).
			\]
			With the same $A^{\pm1}$ and $(x,y)$, the maximum over all $h$ for which $L_h^{t_h}$ lies inside a replacement is
			\[
			\left(\max_h\max_{j\in\{h-1,h\}}\|M_j\|_{\rm F}^2\right)_{A=N,C,O}
			=\left(\frac{605}{36},\frac{343229}{2592},\frac{613153}{5184}\right).
			\]
			For the three replacements in~\eqref{eq:positive-literals} taken alone, \eqref{eq:prefix-columns} gives $\max_h\|M_h\|_{\rm F}^2=178/9,605/36,3157/324<20$, respectively. Let $M=M_{h-1}$ with $L_h^{t_h}$ a factor $X^{\pm1}$ or $Y^{\pm1}$, and let $r=|\varphi|$ and $r'=|\psi|$, where $\varphi$ is the formula with word $A^{\pm1}$ and $\psi$ is its subformula with word $X$ or $Y$. If $A=N$, then $r=r'+3$ as in the proof of Claim~\ref{cl:word-length}, so
			\begin{subequations}\label{eq:branch-prefix-factors}
				\begin{equation}
					\|M\|_{\rm F}\le\sqrt{73/36}<10^{3/12}=10^{(r-r')/12}.
				\end{equation}
				If $A\in\{C,O\}$, then $r-r'\ge6$: at a quantifier $r\ge r'+7$ as in the proof of Claim~\ref{cl:word-length}, and at $\land$ or $\lor$, $r$ is $3$ plus the lengths of the two operands, each at least $3$. Since $\max(6121/648,10973/1296)<10$,
				\begin{equation}
					\|M\|_{\rm F}\le\sqrt{10}=10^{6/12}\le10^{(r-r')/12}.
				\end{equation}
			\end{subequations}
			For empty $U$, $[U]=I_2$ and the claim holds. Otherwise let $r_0>\cdots>r_j$ be the lengths $|\varphi|$ over the nested subwords $W_\sigma(\varphi)^{\pm1}$ of $L_1\cdots L_m$ that contain the last letter of $U$; thus $n\ge r_0$ and $r_j\ge3$. By~\eqref{eq:word-value} and~\eqref{eq:literal-last-run}, $[U]$ is a product of $j$ matrices $M$ as in~\eqref{eq:branch-prefix-factors}, one for each $(r,r')=(r_{i-1},r_i)$, $1\le i\le j$, followed by one matrix $M[L^t]$ as in~\eqref{eq:supp-run-convex}, whose squared norm is $\le\max(20,343229/2592,613153/5184)<133$. Submultiplicativity of $\|\cdot\|_{\rm F}$ gives
			\begin{equation}\label{eq:supp-prefix-telescope}
				\|[U]\|_{\rm F}\le\sqrt{133}\prod_{i=1}^j10^{(r_{i-1}-r_i)/12}
				=\sqrt{133}\,10^{(r_0-r_j)/12}\le\sqrt{133}\,10^{(n-3)/12}.
			\end{equation}
			For $M=\bigl(\begin{smallmatrix}a&b\\c&d\end{smallmatrix}\bigr)$ with determinant one, $M^{-1}=\bigl(\begin{smallmatrix}d&-b\\-c&a\end{smallmatrix}\bigr)$ and $\|M^{-1}\|_{\rm F}^2=\|M\|_{\rm F}^2$. By Cauchy--Schwarz and~\eqref{eq:supp-prefix-telescope},
			\begin{equation}\label{eq:word-prefix-norm}
				\max\{\|[U]\|_\infty,\|[U]^{-1}\|_\infty\}\le\sqrt2\,\|[U]\|_{\rm F}
				\le\sqrt{266}\,10^{(n-3)/12}<17\,10^{(n-3)/12}.\qedhere
			\end{equation}
		\end{claimproof}
		Let $S=\left(\begin{smallmatrix}1&\theta\\\theta&1\end{smallmatrix}\right)$. Its row sums and~\eqref{eq:block-parameter} give $\|S\|_\infty\|S^{-1}\|_\infty=(1+\theta)/(\theta-1)=6(2+\theta+1/\theta)^2<128$. For $1\le i\le j\le m$, let $U,V$ be the prefixes of lengths $m-j,m-i+1$ of $L_1\cdots L_m$. Items 1 and 5 of Lemma~\ref{lm:letters}, Definition~\ref{def:interval} and the chain rule give
		\[
		DT_{[i,j]}((-1,1)^\top)=S[U]^{-1}[V]S^{-1}.
		\]
		By Claim~\ref{cl:encoded-subword} and $10^3<2^{10}$,
		\begin{equation}\label{eq:word-interval-bound}
			\|DT_{[i,j]}((-1,1)^\top)\|_\infty
			\le128\cdot17^2\cdot10^{(n-3)/6}<2^{16+5n/9}\le2^n .
		\end{equation}
		For $i=1,j=m$, $[U]=I_2$ and $[V]=[\mathtt{0}^{V(\Phi)}]$ by~\eqref{eq:word-value}, so $DT_{[1,m]}((-1,1)^\top)=S[\mathtt{0}^{V(\Phi)}]S^{-1}$, which is the third item by item 5 of Lemma~\ref{lm:letters}.
	\end{proof}
	
	Bit $b_k$ selects $\Ttwo{\theta^{2b_k-1}}=\Tblock{\theta^{2b_k-1}}\circ\Tblock{\theta^{1-2b_k}}$. By~\eqref{eq:block-steps}, steps $1,3,5$ of $\Tblock{y}$ are translations by multiples of $(1,1)^\top$ that sum to $\sqrt{1+y}\,(1,1)^\top$, and steps $2,4$ are not translations. Definition~\ref{def:translations} sets $\zeta_i$, $1\le i\le4m$, to the sum of these multiples over all translations that precede the $i$th step of type $2$ or $4$ in $T_{[1,m]}$.
	
	Let $T_{\rm len}$ be the map $\Phi\mapsto m(\Phi)$ of Lemma~\ref{lm:word}.
	\begin{definition}\label{def:translations}
		Fix a closed formula $\Phi$, an integer $m\ge1$ and $b=(b_1,\ldots,b_m)\in\{0,1\}^m$. Use $\theta$ and $\lambda$ from~\eqref{eq:block-parameter} and~\eqref{eq:lambda}. For $1\le i\le4m+1$, define $\zeta_i(b)$ by the following cases, with $1\le k\le m$.
		\[
		\zeta_i(b)=
		\begin{cases}
			(k-1)\bigl(\sqrt{1+\theta}+\sqrt{1+1/\theta}\bigr)+1
			-\dfrac{1}{\sqrt{1+\theta^{1-2b_k}}}, & i=4k-3,\\[4pt]
			(k-1)\bigl(\sqrt{1+\theta}+\sqrt{1+1/\theta}\bigr)
			+\sqrt{1+\theta^{1-2b_k}}-1
			+\dfrac{1}{\sqrt{1+\theta^{1-2b_k}}}, & i=4k-2,\\[4pt]
			(k-1)\bigl(\sqrt{1+\theta}+\sqrt{1+1/\theta}\bigr)
			+\sqrt{1+\theta^{1-2b_k}}+1
			-\dfrac{1}{\sqrt{1+\theta^{2b_k-1}}}, & i=4k-1,\\[4pt]
			k\bigl(\sqrt{1+\theta}+\sqrt{1+1/\theta}\bigr)-1
			+\dfrac{1}{\sqrt{1+\theta^{2b_k-1}}}, & i=4k,\\[4pt]
			m\bigl(\sqrt{1+\theta}+\sqrt{1+1/\theta}\bigr)
			+\lambda, & i=4m+1.
		\end{cases}
		\]
		For $m=T_{\rm len}(\Phi)$ and the word $b$ of Lemma~\ref{lm:word}, set $T_\zeta(I_{\rm grid},i)=\zeta_i(b)$ for $1\le i\le4m+1$. Encode this real number by its rational coefficients in the displayed case, ordered as
		\[
		\left(1,\sqrt{1+\theta},\sqrt{1+1/\theta},
		\frac1{\sqrt{1+\theta}},\frac1{\sqrt{1+1/\theta}}\right).
		\]
		The dot product of the coefficient tuple with this row is $T_\zeta(I_{\rm grid},i)$.
	\end{definition}
	For $i\le4m$, compute $k=\lceil i/4\rceil$ and $b_k$ by Lemma~\ref{lm:word}. Each case of Definition~\ref{def:translations} gives the five coefficients by a fixed number of rational operations.
	
	\subsection[Proof of Lemma~\ref*{lm:terminal}]{Proof of Lemma~\ref{lm:terminal}}\label{app:sequence}
	
	This subsection bounds $z_j(\epsilon)-\bar z_j$ for the points of Definition~\ref{def:sequences}, $0\le j\le10m$.
	For $1\le i\le m$ and $1\le r\le5$, define
	\begin{equation}\label{eq:first-five-steps}
		T_{10(i-1)+r}(\Phi)   = \Tblock{\theta^{1-2b_i}}^{(r)}.
	\end{equation}
	For the same $i$ and $r$, define
	\begin{equation}\label{eq:second-five-steps}
		T_{10(i-1)+5+r}(\Phi) = \Tblock{\theta^{2b_i-1}}^{(r)}.
	\end{equation}
	
	\begin{definition}\label{def:sequences}
		Define the unperturbed points $\bar z_j(\Phi)\in\R^2$ by $\bar z_0=(-1,1)^\top$ and $\bar z_j=T_j\bigl(\bar z_{j-1}\bigr)$ for $1\le j\le10m$. Given a sequence $\epsilon=(\epsilon_0,\ldots,\epsilon_{10m})$ of vectors in $\R^2$ with $\left\lVert \epsilon_j\right\rVert_\infty\le3\cdot2^{-14n}$ for $0\le j\le10m$, define the perturbed points $z_j(\Phi;\epsilon)\in\R^2$ by
		\begin{subequations}\label{eq:perturbed}
			\begin{equation}
				z_0(\epsilon) = (-1,1-2^{-7n})^\top+\epsilon_0.
			\end{equation}
			\begin{equation}
				z_j(\epsilon) = T_j\bigl(z_{j-1}(\epsilon)\bigr)+\epsilon_j \; (1\le j\le10m).
			\end{equation}
		\end{subequations}
		If $z_{j-1}(\epsilon)$ lies outside the domain of $T_j$, the sequence ends at $z_{j-1}(\epsilon)$.
	\end{definition}
	
	\begin{technicallemma}\label{th:word}
		For every closed formula $\Phi$ with $n=n(\Phi)$ and $m$, $b_1,\ldots,b_m$ from Lemma~\ref{lm:word}, and every $\epsilon=(\epsilon_0,\ldots,\epsilon_{10m})\in(\R^2)^{10m+1}$ with $\left\lVert \epsilon_j\right\rVert_\infty\le 3\cdot2^{-14n}$ for all $0\le j\le10m$, recurrence~\eqref{eq:perturbed} defines all $10m+1$ points $z_0(\epsilon),\ldots,z_{10m}(\epsilon)$ and the following bounds hold.
		\begin{enumerate}
			\item\label{eq:sequence-bound} $\displaystyle \max_{0\le j\le10m}\left\lVert z_j(\epsilon)-\bar z_j\right\rVert_\infty\le 2^{-6n}$.
			\item $\displaystyle \left\lVert z_{10m}(\epsilon)-\bigl((-1,1)^\top-2^{-7n}DT_{[1,m]}\bigl((-1,1)^\top\bigr)(0,1)^\top\bigr)\right\rVert_\infty\le 2^{7-n/7}\,2^{-12n}$.
		\end{enumerate}
	\end{technicallemma}
	\begin{proof}
		For $0\le j\le10m$ and $1\le i\le j+1$, define $A_{j:i}=DT_j(\bar z_{j-1})\cdots DT_i(\bar z_{i-1})$, with empty product $I_2$. Define $K=2^{2n/7}$ and fix an integer $0\le j\le10m$ for the following claim.
		\begin{proofclaim}\label{cl:step-products}$\max\{\|A_{j:1}\|_\infty,\|A_{j:1}^{-1}\|_\infty,\|A_{10m:j+1}\|_\infty\}\le K$.\end{proofclaim}
		\begin{claimproof}
			With $L_1\cdots L_m$ as in Lemma~\ref{lm:word}, write $L_1\cdots L_m=UW$ with $|W|=\lfloor j/10\rfloor$ and set $S=\left(\begin{smallmatrix}1&\theta\\\theta&1\end{smallmatrix}\right)$ and $D=A_{j:10|W|+1}$.
			$D$ is a product of $j-10|W|\le9$ matrices $DT_i(\bar z_{i-1})$. By~\eqref{eq:block-steps}, those from steps $1,3,5$ equal $I_2$, and at most four come from steps $2,4$; by items 1 and 3 of Lemma~\ref{lm:letters}, each of these four and its inverse has norm $1+(1+y)\le2+\max(\theta,1/\theta)<4$, $y\in\{\theta,1/\theta\}$. Thus, $\max(\|D\|_\infty,\|D^{-1}\|_\infty)\le4^4$. By items 1 and 5 of Lemma~\ref{lm:letters} and~\eqref{eq:first-five-steps}, \eqref{eq:second-five-steps},
			\begin{equation*}
				A_{j:1}=DS[W]S^{-1}.
			\end{equation*}
			By the same items, $A_{10m:j+1}A_{j:1}=A_{10m:1}=S[U][W]S^{-1}$. Substituting $A_{j:1}=DS[W]S^{-1}$ gives
			\begin{equation*}
				A_{10m:j+1}=S[U]S^{-1}D^{-1}.
			\end{equation*}
			By~\eqref{eq:block-parameter}, $\|S\|_\infty\|S^{-1}\|_\infty=(1+\theta)/(\theta-1)=6(2+\theta+1/\theta)^2<128$.
			The first item of Lemma~\ref{lm:word} gives $[U][W]=[\mathtt{0}^{V(\Phi)}]$, so $[W]=[U]^{-1}[\mathtt{0}^{V(\Phi)}]$, and $\|[\mathtt{0}^{\pm V(\Phi)}]\|_\infty\le7/6$ by~\eqref{eq:word-generators}.
			Thus, by~\eqref{eq:encoded-prefix} applied to the prefix $U$, each of $\|A_{j:1}\|_\infty$, $\|A_{j:1}^{-1}\|_\infty$, $\|A_{10m:j+1}\|_\infty$ is at most
			\begin{equation}
				4^4\cdot128\cdot(7/6)\cdot17\cdot10^{(n-3)/12}
				\le2^{21+5n/18}\le2^{2n/7}.
			\end{equation}
			Here $10^3<2^{10}$ and $n\ge3120>126\cdot21$.
		\end{claimproof}
		Since $m<2^n$ by Lemma~\ref{lm:word},
		\begin{equation}\label{eq:word-fragments}
			2^{10}mK^3\,2^{-2n}<2^{10+n+6n/7-2n}=2^{10-n/7}<1 .
		\end{equation}
		Fix $1\le j\le10m$ and $z\in\R^2$ with $\|z-\bar z_{j-1}\|_\infty\le1/8$. For $0\le i\le10m$ let $e_i=z_i-\bar z_i$ whenever $z_i$ exists.
		\begin{proofclaim}\label{cl:step-taylor}$z\in\operatorname{dom}T_j,\quad\|T_j(z)-T_j(\bar z_{j-1})-DT_j(\bar z_{j-1})(z-\bar z_{j-1})\|_\infty\le4\|z-\bar z_{j-1}\|_\infty^2$.\end{proofclaim}
		\begin{claimproof}
			If $T_j$ is step $1$, $3$ or $5$ of~\eqref{eq:block-steps}, then $T_j(z)=z+c$ on $\R^2$ for a constant $c\in\R^2$, $DT_j=I_2$ and the left side of the inequality is zero. If $T_j$ is step $2$ or $4$, let $a$ be the coordinate of $\bar z_{j-1}$ whose reciprocal appears in $T_j$, and $a+u$ the same coordinate of $z$. By items 1, 2 and 3 of Lemma~\ref{lm:letters}, \mbox{$|a|>\sqrt{10/21}>11/16$} and $\|z\|_\infty<4/3+1/8<8$. Since $|u|\le1/8$, $|a+u|>9/16>1/4$, so $z\in\operatorname{dom}T_j$ by~\eqref{eq:block-steps}. One coordinate of $T_j(z)-T_j(\bar z_{j-1})-DT_j(\bar z_{j-1})(z-\bar z_{j-1})$ is $0$ and the other has absolute value
			\begin{equation}
				\left|\frac1{a+u}-\frac1a+\frac{u}{a^2}\right|
				=\frac{|u|^2}{|a|^2|a+u|}\le\frac{21/10}{9/16}|u|^2\le4|u|^2.\qedhere
			\end{equation}
		\end{claimproof}
		Define $R_0=\epsilon_0$ and $R_i=e_i-DT_i(\bar z_{i-1})e_{i-1}$ for each $1\le i\le10m$ such that $z_i$ exists. Since $DT_j(\bar z_{j-1})A_{j-1:i}=A_{j:i}$ and $A_{j:j+1}=I_2$, iteration gives
		\begin{equation}\label{eq:word-error-sum}
			e_j=A_{j:1}e_0+\sum_{i=1}^j A_{j:i+1}R_i
			=-2^{-7n}A_{j:1}(0,1)^\top+\sum_{i=0}^j A_{j:i+1}R_i .
		\end{equation}
		At $j=0$, \eqref{eq:perturbed} gives $e_0=-2^{-7n}(0,1)^\top+R_0$. Fix $0\le j\le10m$.
		\begin{proofclaim}\label{cl:perturbed-exists}$z_j\in\bar z_j+2K\,2^{-7n}[-1,1]^2,\quad\sum_{i=0}^j\|R_i\|_\infty\le128mK^2 2^{-14n}$.\end{proofclaim}
		\begin{claimproof}
			For $j=0$, \eqref{eq:perturbed} gives
			\begin{equation}\label{eq:perturbed-base}
				\|e_0\|_\infty\le 2^{-7n}(1+3\cdot2^{-7n})\le2K2^{-7n},
				\quad\|R_0\|_\infty\le3\cdot2^{-14n}\le128mK^2 2^{-14n}.
			\end{equation}
			For $j>0$ assume the statement up to $j-1$. Since $2K2^{-7n}\le2^{-6n}<1/8$, Claim~\ref{cl:step-taylor} with $z=z_{j-1}$ gives $z_{j-1}\in\operatorname{dom}T_j$, so $z_j$ exists by~\eqref{eq:perturbed}.
			If $i\ge1$ and $i\bmod5\notin\{2,4\}$, then $T_i$ is a translation by~\eqref{eq:first-five-steps}, \eqref{eq:second-five-steps} and~\eqref{eq:block-steps}, so $R_i=\epsilon_i$. By Claim~\ref{cl:step-taylor} and the induction hypothesis,
			\begin{equation}\label{eq:word-defects}
				\begin{aligned}
					\sum_{i=0}^j\|R_i\|_\infty
					&\le3(j+1)2^{-14n}+4\!\sum_{\substack{1\le i\le j\\i\bmod 5\in\{2,4\}}}\!\|e_{i-1}\|_\infty^2\\
					&\le\big(3(10m+1)+16m(2K)^2\big)2^{-14n}
					\le128mK^2\,2^{-14n}.
				\end{aligned}
			\end{equation}
			By $A_{j:1}=A_{j:i+1}A_{i:1}$ and Claim~\ref{cl:step-products},
			\begin{equation}\label{eq:word-middle-product}
				\|A_{j:i+1}\|_\infty=\|A_{j:1}A_{i:1}^{-1}\|_\infty
				\le\|A_{j:1}\|_\infty\|A_{i:1}^{-1}\|_\infty\le K^2 \quad(0\le i\le j).
			\end{equation}
			Equation~\eqref{eq:word-error-sum}, Claim~\ref{cl:step-products} for $A_{j:1}$, \eqref{eq:word-middle-product}, \eqref{eq:word-defects} and~\eqref{eq:word-fragments} give
			\begin{equation}\label{eq:supp-word-error-bootstrap}
				\|e_j\|_\infty\le K2^{-7n}\bigl(1+128mK^3\,2^{-7n}\bigr)
				\le K2^{-7n}\bigl(1+2^{-5n}/8\bigr)\le2K2^{-7n}.\qedhere
			\end{equation}
		\end{claimproof}
		For $j=10m$, Claim~\ref{cl:step-products} bounds each $\|A_{10m:i+1}\|_\infty$ by $K$. Claim~\ref{cl:perturbed-exists} and~\eqref{eq:word-error-sum}, \eqref{eq:word-fragments} give
		\begin{equation}\label{eq:supp-word-final-error}
			\|e_{10m}+2^{-7n}A_{10m:1}(0,1)^\top\|_\infty
			\le128mK^3\,2^{-14n}<2^{7+n+6n/7-14n}=2^{7-n/7}\,2^{-12n}.
		\end{equation}
		Claim~\ref{cl:perturbed-exists} gives $\|e_j\|_\infty\le2K2^{-7n}=2^{1-47n/7}\le2^{-6n}$. By item 1 of Lemma~\ref{lm:letters}, \eqref{eq:first-five-steps}, \eqref{eq:second-five-steps} and Definition~\ref{def:interval}, $\bar z_{10m}=\bar z_0$ and $A_{10m:1}=DT_{[1,m]}(\bar z_0)$ in~\eqref{eq:supp-word-final-error}. Since $e_{10m}=z_{10m}(\epsilon)-(-1,1)^\top$, \eqref{eq:supp-word-final-error} is the second bound of the lemma.
	\end{proof}
	
	With $\lambda$ from~\eqref{eq:lambda} and $z_{10m}(\epsilon)$ from Definition~\ref{def:sequences}, define
	\[
	a_\ast(\Phi;\epsilon)=(z_{10m}(\epsilon))_1+\lambda .
	\]
	
	\begin{lemma}\label{lm:terminal}
		For every closed formula $\Phi$ with $n=n(\Phi)$ and $m$, $b_1,\ldots,b_m$ from Lemma~\ref{lm:word}, and every $\epsilon=(\epsilon_0,\ldots,\epsilon_{10m})\in(\R^2)^{10m+1}$ satisfying $\|\epsilon_j\|_\infty\le3\cdot2^{-14n}$ for $j\in\{0,\ldots,10m\}$,
		\[
		\Big|a_\ast(\epsilon)-2^{-12n}+[V(\Phi)=0](1+1/\theta)^2\,2^{-7n}\Big|\le 2^{7-n/7}\,2^{-12n}+2^{-14n}.
		\]
	\end{lemma}
	\begin{proof}
		The third item of Lemma~\ref{lm:word} and item 4 of Lemma~\ref{lm:letters} give, in the standard basis,
		\[
		\big(DT_{[1,m]}((-1,1)^\top)\big)_{12}
		=V(\Phi)\big(D\Ttwo{1/\theta}((-1,1)^\top)\big)_{12}
		=-V(\Phi)(1+1/\theta)^2 .
		\]
		Substitute $a_\ast=(z_{10m})_1+\lambda$ and $[V(\Phi)=0]=1-V(\Phi)$. By the triangle inequality, the second bound of Lemma~\ref{th:word} together with the entry above, and $0\le x-\lfloor x\rfloor<1$ in~\eqref{eq:lambda},
		\begin{equation}
			\begin{aligned}
				\big|a_\ast-2^{-12n}+[V(\Phi)=0](1+1/\theta)^2 2^{-7n}\big|
				&\le\big|(z_{10m})_1+1-V(\Phi)(1+1/\theta)^2 2^{-7n}\big|\\
				&\quad+\big|\lambda-1+(1+1/\theta)^2 2^{-7n}-2^{-12n}\big|\\
				&\le2^{7-n/7}\,2^{-12n}+2^{-14n}.\quad\text{\qedhere}
			\end{aligned}
		\end{equation}
	\end{proof}
	
	\subsection[Proof of Lemma~\ref*{cl:grid-integer-output}]{Proof of Lemma~\ref{cl:grid-integer-output}}\label{app:grid-proof}
	
	Fix a closed $\Phi$, $n=n(\Phi)$ and $m=T_{\rm len}(\Phi)$. Use the bits $b_k$ of Lemma~\ref{lm:word} and the numbers $\zeta_i$ of Definition~\ref{def:translations}.
	\begin{claim}\label{cl:grid-spacing}$\min\{\zeta_1,\min_{1\le i\le4m}(\zeta_{i+1}-\zeta_i),(m+1)(\sqrt{1+\theta}+\sqrt{1+1/\theta})-\zeta_{4m+1}\}>1/4$.\end{claim}
	\begin{claimproof}
		For $1\le k\le m$ and $j\in\{2k-1,2k\}$ define $u_j=\sqrt{1+\theta^{(-1)^{j+1}(1-2b_k)}}$. Equation~\eqref{eq:block-parameter} gives $16/9<21/11<u_j^2<21/10<9/4$, hence $4/3<u_j<3/2$. Since $1<(1+1/\theta)^2<4$, equation~\eqref{eq:lambda} gives
		\[
		0<1-4\,2^{-7n}-2^{-14n}<\lambda\le1-(1-2^{-5n})2^{-7n}<1.
		\]
		By Definition~\ref{def:translations} and $u_1+u_2=\sqrt{1+\theta}+\sqrt{1+1/\theta}$,
		\[
		\min\{\zeta_1,(m+1)(u_1+u_2)-\zeta_{4m+1}\}=\min\{1-u_1^{-1},u_1+u_2-\lambda\}>\min\{1/4,8/3-1\}=1/4.
		\]
		By Definition~\ref{def:translations},
		\begin{equation*}
			\zeta_{2j}-\zeta_{2j-1}
			=(u_j-1+u_j^{-1})-(1-u_j^{-1})=u_j-2+2/u_j>2/3 \quad (1\le j\le2m).
		\end{equation*}
		Also by Definition~\ref{def:translations},
		\begin{equation*}
			\zeta_{2j+1}-\zeta_{2j}
			=(1-u_j^{-1})+(1-u_{j+1}^{-1})>2-2(3/4)=1/2 \quad (1\le j<2m).
		\end{equation*}
		For $i=4m$,
		\begin{equation*}
			\zeta_{4m+1}-\zeta_{4m}=\lambda+1-u_{2m}^{-1}>1/4.\qedhere
		\end{equation*}
	\end{claimproof}
	Set $p=35n+\lceil\log_2(6(m+1))\rceil$. For $1\le i\le4m+1$ define
	\begin{equation}\label{eq:grid-code-fraction}
		H_i=\left\lfloor2^p\sqrt{1-\frac{2^{-21n}\zeta_i}{(m+1)(\sqrt{1+\theta}+\sqrt{1+1/\theta})}}\right\rfloor .
	\end{equation}
	By Claim~\ref{cl:grid-spacing} the fraction under the radical is in $(0,2^{-21n})$. Hence,
	\[
	0<\lfloor 2^p\sqrt{1-2^{-21n}}\rfloor\le H_i<2^p.
	\]
	To compute the circuit for $H_i$, we need exact comparisons of algebraic numbers.
	Fix the number $d$ of real variables. A sign formula is built from $p(x)\mathrel{\diamond}0$, $p\in\Q[x_1,\ldots,x_d]$, $\diamond\in\{<,=,>\}$, by $\neg,\land,\lor,\exists,\forall$ over $\R$. Its input length counts the formula and, for each polynomial $p$ in it, the coefficients, encoded as rationals, of all monomials of degree at most $\deg p$ (the dense encoding of $p$). A set is semialgebraic if a quantifier-free sign formula defines it; a function is semialgebraic if its graph is.
	A cylindrical decomposition is a sequence $\mathcal D_0,\ldots,\mathcal D_d$ with $\mathcal D_0=\{\{()\}\}$ in which, for $1\le k\le d$, $\mathcal D_k$ is obtained from $\mathcal D_{k-1}$ as follows. Over each $C\in\mathcal D_{k-1}$ take continuous semialgebraic functions $\rho_1<\cdots<\rho_j$ on $C$, allowing $j=0$. With $\rho_0=-\infty,\ \rho_{j+1}=+\infty$, its sections over $C$ are
	\[
	\{(x,\rho_i(x)):x\in C\}\quad(1\le i\le j)
	\]
	and its sectors are
	\[
	\{(x,t):x\in C,\ \rho_i(x)<t<\rho_{i+1}(x)\}\quad(0\le i\le j).
	\]
	The set $\mathcal D_k$ consists of all sections and sectors over all $C\in\mathcal D_{k-1}$; the elements of $\mathcal D_d$ are called cells. For a set $\mathcal P$ of polynomials, the decomposition is $\mathcal P$-sign-invariant if, for every $p\in\mathcal P$,
	\[
	\operatorname{sgn}p(x)=\operatorname{sgn}p(y)
	\]
	whenever $x,y$ belong to the same cell.
	
	Let $\mathcal P\subset\Q[x_1,\dots,x_d]$ be finite and let $\varphi$ be a sign formula whose polynomials belong to $\mathcal P$, with $k$ free variables. Denote their total input length by $N$.
	\begin{technicallemma}\label{cl:orb-algebra}
		In $N^{O_d(1)}$ bit operations one can compute a $\mathcal P$-sign-invariant cylindrical decomposition, its projection polynomials, ordered sections, an algebraic sample point in each cell, and a quantifier-free $\psi$ satisfying $\forall x\in\R^k,\ \psi(x)\iff\varphi(x)$~\cite[Algs.~11.2, 11.13, 11.16]{bpr}.
	\end{technicallemma}
	Set $H_i=0$ for integers $i\notin\{1,\ldots,4m+1\}$ with $0\le i<2^{\lceil\log_2(4m+2)\rceil}$. Below, $C$ is a NAND circuit with $\lceil\log_2(4m+2)\rceil$ input bits and $p+1$ output bits: an acceptance bit and $p$ data bits, the binary digits of an integer, most significant first. Bit time is the number of steps of a deterministic Turing machine; polynomial bit time means bit time polynomial in the bit length of the input.
	\begin{technicallemma}\label{cl:grid-circuit}
		Given $I_{\rm grid}$, one can construct in polynomial bit time a NAND circuit $C$ of $O(n^2)$ gates with $C(i)=([1\le i\le4m+1],H_i)$ for every $\lceil\log_2(4m+2)\rceil$-bit input $i$.
	\end{technicallemma}
	\begin{proof}
		Define $u=\sqrt{1+\theta}$, $v=\sqrt{1+1/\theta}$ and $L=2^{2p-21n}$. For $1\le i\le4m+1$ set $j=\lfloor(i-1)/4\rfloor$. By Definition~\ref{def:translations}, $\zeta_i=j(u+v)+c_i$. At $i=4m+1$ take $c_i=\lambda$. Otherwise $c_i$ is entry $1+((i-1)\bmod4)$ of
		\[
		(1-1/u,\ u-1+1/u,\ u+1-1/v,\ u+v-1+1/v),
		\]
		with $u$ and $v$ exchanged when $b_{j+1}=1$. For $q\in\{u,v\}$, $0<1-1/q<1<q$ gives 
		\[
		(1-1/q,q-(1-1/q))\in(0,q)^2.
		\]
		Hence, $0<c_i<u+v$ for $i\le4m$ and both values of $b_{j+1}$. For $i=4m+1$, $0<c_i=\lambda<1<u+v$ by~\eqref{eq:lambda}.
		Each $c_i$ is one of at most $2\cdot4+1=9$ expressions $c$ in $u,v,\lambda$. The triple $(x,u,v)=(\theta,\sqrt{1+\theta},\sqrt{1+1/\theta})$ is the unique solution of
		\begin{equation}\label{eq:grid-circuit-algebraic}
			1<x<11/10,\quad u,v>0,\quad
			\bigl(6(x-1)(x+1)^3,u^2,xv^2\bigr)=(x^2,1+x,x+1).
		\end{equation}
		Indeed, $x=\theta$ by~\eqref{eq:block-unique}. For each $c$ define $A_c$ by the first equality below; since $uv>0$ and $0<c<u+v$, the second equality holds:
		\begin{equation}\label{eq:grid-ceiling-test}
			A_c=\left\lceil\frac{Lc}{u+v}\right\rceil
			=\min\{a\in\{1,\ldots,L\}:\,Luvc\le a\,uv(u+v)\}.
		\end{equation}
		For each $c$, apply \hyperlink{supp-integer-bisection}{integer bisection} on $\{1,\ldots,L\}$ with $B(a)=[Luvc\le a\,uv(u+v)]$. Both $uvc$ and $uv(u+v)$ are polynomials in $u,v$ with coefficients in $\{0,\pm1,\pm\lambda\}$. Hence $B(a)$ is the truth value of the sign formula $\exists x\,\exists u\,\exists v$ (\eqref{eq:grid-circuit-algebraic} $\land$ $Luvc\le a\,uv(u+v)$), which Lemma~\ref{cl:orb-algebra} with $d=3$ decides in time polynomial in its input length. The nine searches use at most $9\lceil\log_2 L\rceil$ tests on $O(n)$-bit coefficients, since $p=O(n)$ and $2^{14n}\lambda\in\mathbb Z$.
		For $0\le h<2^p$ integral, \eqref{eq:grid-code-fraction}, $\zeta_i=j(u+v)+c_i$ and $L=2^{2p-21n}$ give
		\begin{align*}
			h\le H_i &\iff (m+1)h^2\le(m+1)2^{2p}-Lj-Lc_i/(u+v)\\
			&\iff (m+1)h^2\le(m+1)2^{2p}-Lj-A_{c_i}.
		\end{align*}
		The second equivalence uses integrality of $(m+1)(2^{2p}-h^2)-Lj$. Taking the largest such $h$,
		\[
		H_i=\left\lfloor\sqrt{\left\lfloor\frac{(m+1)2^{2p}-Lj-A_{c_i}}{m+1}\right\rfloor}\right\rfloor .
		\]
		For $1\le i\le4m+1$, the circuit selects $A_{c_i}$ among the nine precomputed integers $A_c$ by~\eqref{eq:nand-select}, using $O(p)$ gates, from $(i-1)\bmod4$, $[i=4m+1]$ and $b_{j+1}$; for $j<m$, the bit $b_{j+1}$ is computed by the circuit of Lemma~\ref{lm:word}. The equivalence above at $h=0\le H_i$ and $p=O(n)$ give
		\begin{equation}\label{eq:grid-circuit-width}
			0\le(m+1)2^{2p}-Lj-A_{c_i}<(m+1)2^{2p},\quad
			2p+\lceil\log_2(m+1)\rceil+1=O(n).
		\end{equation}
		For an arbitrary input $i$, define $a=[1\le i\le4m+1]$. The output is $(a,aH_{ai+1-a})$. By~\eqref{eq:grid-circuit-width} and Lemma~\ref{lm:bit-arithmetic}, the circuit has $O(n^2)$ gates and is constructible in polynomial time.
	\end{proof}
	For positive integers $\alpha,\beta$, positive rational $\gamma$, and $k_1,\ldots,k_{4m+1}\in\mathbb Z$, consider the following conditions.
	\begin{subequations}\label{eq:grid-integer-bounds}
		\begin{equation}2^{21n}<\gamma<\alpha/3.\end{equation}
		\begin{equation}\beta=(3k_1+1)^2+2\alpha<(3\gamma)^2.\end{equation}
		For $1\le i\le4m+1$,
		\begin{equation}(-1)^i(3k_i+1)>0.\end{equation}
		\begin{equation}(3k_1+1)^2>\cdots>(3k_{4m+1}+1)^2>2\alpha.\end{equation}
		\begin{equation}(3\gamma)^2/\alpha>8(m+1)^2\,2^{70n}.\end{equation}
		For the $\zeta_i$ of Definition~\ref{def:translations},
		\begin{equation}
			\max_{1\le i\le4m+1}\left|2^{21n}(m+1)(\sqrt{1+\theta}+\sqrt{1+1/\theta})\left(1-\frac{(3k_i+1)^2}{(3\gamma)^2}\right)-\zeta_i\right|\le2^{-14n}.
		\end{equation}
	\end{subequations}
	\begin{technicallemma}\label{cl:grid-integer-output}
		Given $I_{\rm grid}$, one can compute a triple $(\alpha,\beta,\gamma)\in\mathbb Z_{>0}^2\times\Q_{>0}$ of $O(n^4)$ bits and, on each binary integer $1\le i\le4m+1$, an integer $k_i$, in polynomial bit time. These values satisfy~\eqref{eq:grid-integer-bounds} and
		\[
		\{k\in\mathbb Z:(3k+1)^2\le\beta,\ (3k+1)^2\equiv\beta\pmod\alpha\}
		=\{k_i:1\le i\le4m+1\}.
		\]
	\end{technicallemma}
	\begin{proof}
		In the circuit of Lemma~\ref{cl:grid-circuit}, use $1=x\uparrow(x\uparrow x)$, $0=1\uparrow1$ for any input bit $x$, and copy each output $b$ by $(b\uparrow b)\uparrow(b\uparrow b)$. Let $g$ be the number of its gates and $v$ the number of its wires (input bits and gate outputs).
		Number the wires so that wires $1,\ldots,p$ carry the data bits, most significant first, wire $p+1$ carries the acceptance bit, and wire $p+2$ carries the least significant bit of the input $i$.
		\par Number the gates $1,\ldots,g$ so that each input wire of gate $h$ is an input wire of the circuit or the output wire of a gate $h'<h$. For $1\le h\le g$, let $a_h,b_h,o_h\in\{1,\ldots,v\}$ be the numbers of the two input wires and the output wire of gate $h$. Define $w=(w_j)_{j=1}^{v+g+1}\in\mathbb Z^{v+g+1}$ by
		\begin{equation}\label{eq:grid-weights}
			\begin{aligned}
				\sum_{j=1}^{v+g+1}\sigma_jw_j={}&2^{p+1}\left(4^g(\sigma_{p+1}-\sigma_{v+g+1})+\sum_{h=1}^g4^{h-1}
				(\sigma_{a_h}+\sigma_{b_h}+2\sigma_{o_h}-\sigma_{v+h}-\sigma_{v+g+1})\right)\\
				&+\sigma_{v+g+1}+\sum_{j=1}^p2^{p-j}(\sigma_j+\sigma_{v+g+1})\; (\sigma\in\mathbb Z^{v+g+1}).
			\end{aligned}
		\end{equation}
		Substitution of the $j$th coordinate vector gives $w_j$. Below, $\sigma\in\{-1,1\}^{v+g+1}$ and $\cdot$ denotes the dot product.
		In Claim~\ref{cl:gate-balance}, $\sigma_{v+g+1}=1$.
		\begin{proofclaim}\label{cl:gate-balance}$|\sigma\cdot w|<2^{p+1}\iff \sigma_{p+1}=1\ \land\ (\forall h\in\{1,\ldots,g\},\ \sigma_{a_h}+\sigma_{b_h}+2\sigma_{o_h}-\sigma_{v+h}=1)$.\end{proofclaim}
		\begin{claimproof}
			Define $r=1+\sum_{j=1}^p2^{p-j}(\sigma_j+1)$, $d_{g+1}=(\sigma_{p+1}-1)/2$ and $d_h=(\sigma_{a_h}+\sigma_{b_h}+2\sigma_{o_h}-\sigma_{v+h}-1)/2$ for $1\le h\le g$. Since $1\le r<2^{p+1}$, equation~\eqref{eq:grid-weights} gives
			\begin{equation}\label{eq:supp-grid-digit-test}
				|\sigma\cdot w|=\left|r+2^{p+2}\sum_{h=1}^{g+1}4^{h-1}d_h\right|<2^{p+1}
				\iff\sum_{h=1}^{g+1}4^{h-1}d_h=0 .
			\end{equation}
			If $h$ is the least index with $d_h\ne0$, equation~\eqref{eq:supp-grid-digit-test} would imply
			\begin{equation}\label{eq:word-base-four}
				d_h=-4\sum_{j=h+1}^{g+1}4^{j-h-1}d_j
				\in4\mathbb Z\cap\{-3,-2,-1,1,2,3\}=\varnothing .
			\end{equation}
			Thus, $\sum_{h=1}^{g+1}4^{h-1}d_h=0$ if and only if $d_1=\cdots=d_{g+1}=0$, and these equations are the conditions on the right of the claim.
		\end{claimproof}
		For an input $i$ of $C$ define $\sigma(i)\in\{-1,1\}^{v+g+1}$ as follows: for $1\le j\le v$, $\sigma_j(i)=2u-1$, where $u$ is the bit on wire $j$; for $1\le h\le g$, $\sigma_{v+h}(i)=2b-1$, where $b$ is the sum modulo $2$ of the two input bits of gate $h$; and $\sigma_{v+g+1}(i)=1$.

		\begin{proofclaim}\label{cl:grid-balance}$i\mapsto\sigma(i):\{1,\ldots,4m+1\}\xrightarrow{\sim}\{\sigma\in\{-1,1\}^{v+g+1}:\sigma_{v+g+1}=1,\ |\sigma\cdot w|<2^{p+1}\}$.\end{proofclaim}
		\begin{claimproof}
			For gate $h$ in Claim~\ref{cl:gate-balance} set $(x,y,z,b)=(1+\sigma_{a_h},1+\sigma_{b_h},1+\sigma_{o_h},1+\sigma_{v+h})/2$.
			Substitution gives $\sigma_{a_h}+\sigma_{b_h}+2\sigma_{o_h}-\sigma_{v+h}-1=2(x+y+2z-b-2)$.
			Thus, the equation for gate $h$ in Claim~\ref{cl:gate-balance} holds exactly when
			\begin{equation}\label{eq:balance-gate}
				x+y+2z-b=2
				\iff (x+y,z,b)\in\{(0,1,0),(1,1,1),(2,0,0)\}
				\iff (z,b)=(1-xy,(x+y)\bmod2).
			\end{equation}
			For $0\le r<\lceil\log_2(4m+2)\rceil$, let $j_r$ be the number of the input wire carrying the binary digit of weight $2^r$ of $i$. For any $\sigma$ in the set on the right of the claim define
			\begin{equation}\label{eq:grid-decode-wires}
				i(\sigma)=\sum_{r=0}^{\lceil\log_2(4m+2)\rceil-1}2^r(1+\sigma_{j_r})/2 .
			\end{equation}
			By Claim~\ref{cl:gate-balance} and~\eqref{eq:balance-gate}, for each gate $h$ the entries $\sigma_{o_h}$ and $\sigma_{v+h}$ are the ones that the definition of $\sigma(i(\sigma))$ assigns, given $\sigma_{a_h},\sigma_{b_h}$. Induction on $h$ gives $\sigma=\sigma(i(\sigma))$. Since wire $p+1$ carries $[1\le i\le4m+1]$ and $\sigma_{p+1}=1$ by Claim~\ref{cl:gate-balance},
			\begin{subequations}\label{eq:grid-balance-inverses}
				\begin{equation}
					(1+\sigma_{p+1})/2=[1\le i(\sigma)\le4m+1]=1.
				\end{equation}
				Conversely, for $1\le i\le4m+1$, $\sigma(i)$ satisfies the right side of Claim~\ref{cl:gate-balance} by~\eqref{eq:balance-gate} and because wire $p+1$ carries $[1\le i\le4m+1]=1$, and $i(\sigma(i))=i$ by~\eqref{eq:grid-decode-wires}. Hence
				\begin{equation}
					i(\sigma(i))=i,\quad \sigma(i(\sigma))=\sigma .\qedhere
				\end{equation}
			\end{subequations}
		\end{claimproof}
		For $1\le i\le4m+1$, wires $1,\ldots,p$ carry the binary digits of $H_i$ and wire $p+2$ carries $i\bmod2$. Since $\sigma(i)$ satisfies the right side of Claim~\ref{cl:gate-balance}, \eqref{eq:grid-weights} gives
		\begin{subequations}\label{eq:wire-code}
			\begin{equation}
				\sigma(i)\cdot w=1+\sum_{j=1}^p2^{p-j}(1+\sigma_j(i))=2H_i+1.
			\end{equation}
			By the definition of $\sigma(i)$,
			\begin{equation}
				-\sigma_{p+2}(i)=1-2(i\bmod2)=(-1)^i.
			\end{equation}
		\end{subequations}
		
		Let $q_1<\cdots<q_{v+g+1}$ be the first $v+g+1$ primes greater than $3$ and $D=1+2^{p+1}+\sum_{j=1}^{v+g+1}|w_j|$.
		\begin{enumerate}
			\item For each $j$, set $Q_j\leftarrow\min\{q_j^e:e\in\mathbb N,\ q_j^e>3(v+g+1)D\}$.
			\item For $j=v+g+1,\ldots,1$, update only $Q_j$ by
			\begin{equation}\label{eq:grid-exponent-choice}
				Q_j\gets q_j^{\min\{e\in\mathbb N:3D(q_j^{-e}+\sum_{h\ne j}Q_h^{-1})<1\}} .
			\end{equation} 
		\end{enumerate}
		After step 1, $Q_j/q_j\le3(v+g+1)D<Q_j$ for every $j$, hence $3D\sum_jQ_j^{-1}<1$. In step 2 at index $j$, the current exponent $e=\log_{q_j}Q_j$ satisfies the inequality in~\eqref{eq:grid-exponent-choice}. The minimum is at most $e$, so $Q_j\le3q_j(v+g+1)D$ throughout. After each update the inequality in~\eqref{eq:grid-exponent-choice} holds, so at the end
		\begin{equation}\label{eq:grid-reciprocal}
			3D\sum_j Q_j^{-1}<1 .
		\end{equation}
		Define $\alpha=\prod_j Q_j$ and $\gamma=2^{p+1}\alpha/(3D)$.
		For each $j\in\{1,\ldots,v+g+1\}$, compute $c_j$ as follows.
		\begin{enumerate}
			\item Set $x\leftarrow Q_jw_j/D$ and $a\leftarrow(-[j=p+2](\alpha/Q_j))\bmod3$.
			\item Set $k_0\leftarrow a+3\lfloor(x-a)/3\rfloor$.
			\item Among $k\in\{k_0-3,k_0,k_0+3\}\setminus q_j\mathbb Z$, choose the one minimizing $(|k-x|,k)$ in lexicographic order. Set $c_j\leftarrow(\alpha/Q_j)k$.
		\end{enumerate}
		Since $3\nmid\alpha$, $(\alpha/Q_j)^2\equiv1\pmod3$, so $(\alpha/Q_j)a\equiv-[j=p+2]\pmod3$. Since $q_j>3$,
		\begin{subequations}\label{eq:grid-coordinate-rounding}
			\begin{equation}
				k_0\le x<k_0+3,\quad q_j\nmid((k_0+3)-k_0)
				\implies \min_{u\in\{k_0,k_0+3\}\setminus q_j\mathbb Z}|u-x|\le3.
			\end{equation}
			Multiplication by $\alpha/Q_j$ gives
			\begin{equation}
				|c_j-\alpha w_j/D|\le3\alpha/Q_j,\quad q_j\nmid c_j,\quad c_j\equiv-[j=p+2]\pmod3 .
			\end{equation}
		\end{subequations}
		For $c=(c_j)_{j=1}^{v+g+1}$ and $\sigma\in\{-1,1\}^{v+g+1}$, \eqref{eq:grid-coordinate-rounding} gives
		\begin{subequations}\label{eq:grid-rounding}
			\begin{equation}
				|c_j-3\gamma w_j/2^{p+1}|\le3\alpha/Q_j.
			\end{equation}
			Multiplying by $2^{p+1}/(3\gamma)=D/\alpha$, summing over $j$ and applying~\eqref{eq:grid-reciprocal} gives
			\begin{equation}
				\left|\frac{2^{p+1}}{3\gamma}\,\sigma\cdot c-\sigma\cdot w\right|\le3D\sum_{j=1}^{v+g+1}Q_j^{-1}<1 .
			\end{equation}
		\end{subequations}
		For $1\le i\le4m+1$, the congruences $c_j\equiv-[j=p+2]\pmod3$ in~\eqref{eq:grid-coordinate-rounding} and~\eqref{eq:wire-code} give \[
		\sigma(i)\cdot c\equiv-\sigma_{p+2}(i)=(-1)^i\pmod3.
		\]
		Define $s=\sqrt{1+\theta}+\sqrt{1+1/\theta}<3$. Set $k_i=((-1)^i\,\sigma(i)\cdot c-1)/3\in\mathbb Z$. By~\eqref{eq:wire-code} and~\eqref{eq:grid-rounding},
		\begin{subequations}\label{eq:grid-normalized-root}
			\begin{equation}
				\left|\frac{\sigma(i)\cdot c}{3\gamma}-\frac{H_i+1/2}{2^p}\right|<2^{-p-1}.
			\end{equation}
			Since $0\le y-\lfloor y\rfloor<1$ for the argument $y$ of the floor in~\eqref{eq:grid-code-fraction},
			\[
			\left|\frac{H_i+1/2}{2^p}-\sqrt{1-\frac{2^{-21n}\zeta_i}{(m+1)s}}\right|\le2^{-p-1}.
			\]
			The triangle inequality gives
			\begin{equation}
				\left|\frac{\sigma(i)\cdot c}{3\gamma}-\sqrt{1-\frac{2^{-21n}\zeta_i}{(m+1)s}}\right|<2^{-p}.
			\end{equation}
		\end{subequations}
		Claim~\ref{cl:grid-spacing} gives $\zeta_i>1/4$. Since $s<3$ and $1-\sqrt{1-x}=x/(1+\sqrt{1-x})\ge x/2$ for $0<x<1$,
		\[
		2^p\left(1-\sqrt{1-\frac{2^{-21n}\zeta_i}{(m+1)s}}\right)>\frac{2^{p-21n}}{24(m+1)}\ge2^{14n}/4>3.
		\]
		With~\eqref{eq:grid-normalized-root} and $\zeta_i<(m+1)s$ (Claim~\ref{cl:grid-spacing}) this gives $1/2<(\sigma(i)\cdot c)/(3\gamma)<1-2^{1-p}$. Since $(\sigma(i)\cdot c)^2=(3k_i+1)^2$ and $|a^2-b^2|\le2|a-b|$ for $a,b\in[0,1]$, \eqref{eq:grid-normalized-root} gives, for every $1\le i\le4m+1$,
		\begin{equation}\label{eq:grid-order-error}
			\left|2^{21n}(m+1)s\left(1-\frac{(3k_i+1)^2}{(3\gamma)^2}\right)-\zeta_i\right|
			<2^{21n+1-p}(m+1)s<6(m+1)2^{21n-p}\le2^{-14n}.
		\end{equation}
		For $1\le i\le4m$, \eqref{eq:grid-order-error} at $i$ and $i+1$ and Claim~\ref{cl:grid-spacing} give $\frac{2^{21n}(m+1)s\big((3k_i+1)^2-(3k_{i+1}+1)^2\big)}{(3\gamma)^2}>\frac14-2^{1-14n}>0$.
		Define
		\begin{subequations}\label{eq:grid-outputs}
			\begin{equation}
				\beta=(3k_1+1)^2+2\alpha.
			\end{equation}
			Set
			\begin{equation}
				T_{\rm grid}(I_{\rm grid})=(\alpha,\beta,\gamma).
			\end{equation}
		\end{subequations}
		Equation~\eqref{eq:grid-reciprocal} gives $Q_j>3D$ for every $j$, hence $\alpha>(3D)^{v+g+1}\ge9D^2$.
		\par Since $2^{p+1}<D$, $\alpha>9D^2$ and $p\ge35n$, $2^{21n}<2^{p+1}/3<\gamma<\alpha/3$ and $(3\gamma)^2/\alpha=2^{2p+2}\alpha/D^2>8\cdot2^{2p+2}$.
		Since $0<(\sigma(1)\cdot c)/(3\gamma)<1-2^{1-p}$, $(\sigma(1)\cdot c)^2=(3k_1+1)^2$ and $(3\gamma)^2/\alpha>2^p$, $1-(3k_1+1)^2/(3\gamma)^2>2^{1-p}>2\alpha/(3\gamma)^2$.
		With the strict decrease of $(3k_i+1)^2$ in $i$ shown above and~\eqref{eq:grid-outputs},
		\begin{subequations}\label{eq:grid-cutoff}
			\begin{equation}
				(3k_i+1)^2\le (3k_1+1)^2<\beta<(3\gamma)^2.
			\end{equation}
			Since $\beta-(3k_1+1)^2=2\alpha$,
			\begin{equation}
				\beta\equiv (3k_1+1)^2\pmod\alpha .
			\end{equation}
		\end{subequations}
		\begin{proofclaim}\label{cl:grid-roots}$\{Y\in\mathbb Z:Y^2\equiv\beta\pmod\alpha,\ Y^2\le\beta\}=\{\sigma\cdot c:\sigma\in\{-1,1\}^{v+g+1},\ |\sigma\cdot w|<2^{p+1}\}$.\end{proofclaim}
		\begin{claimproof}
			Fix $Y\in\mathbb Z$. For each $j$, $Q_j\mid c_h$ if $h\ne j$, hence $\beta\equiv(\sigma(1)\cdot c)^2\equiv c_j^2\pmod{Q_j}$ by~\eqref{eq:grid-cutoff} and $(\sigma(1)\cdot c)^2=(3k_1+1)^2$. By~\eqref{eq:grid-coordinate-rounding}, $q_j\nmid2c_j$. As $\gcd(Y-c_j,Y+c_j)\mid2c_j$, at least one factor is coprime to $Q_j$, so
			\begin{equation}\label{eq:grid-prime-power-root}
				Q_j\mid (Y-c_j)(Y+c_j)
				\iff \#\{\epsilon\in\{-1,1\}:Q_j\mid Y-\epsilon c_j\}=1 .
			\end{equation}
			For every $\sigma\in\{-1,1\}^{v+g+1}$, $\sigma\cdot c\equiv\sigma_j c_j\pmod{Q_j}$. Since the $Q_j$ are pairwise coprime and \mbox{$\alpha=\prod_jQ_j$},~\eqref{eq:grid-prime-power-root} gives
			\begin{equation}\label{eq:root-crt}
				Y^2\equiv\beta\pmod\alpha
				\iff\#\{\sigma\in\{-1,1\}^{v+g+1}:Y\equiv\sigma\cdot c\pmod\alpha\}=1 .
			\end{equation}
			If $Y^2\le\beta$, then $|Y|<3\gamma$ by~\eqref{eq:grid-cutoff}. For every $\sigma\in\{-1,1\}^{v+g+1}$, \eqref{eq:grid-rounding}, $|\sigma\cdot w|\le\sum_j|w_j|$, $\gamma=2^{p+1}\alpha/(3D)$ and $D=1+2^{p+1}+\sum_j|w_j|$ give
			\[
			|Y|+|\sigma\cdot c|<3\gamma\left(1+\frac{\sum_j|w_j|+1}{2^{p+1}}\right)=\alpha .
			\]
			If also $Y^2\equiv\beta\pmod\alpha$, the $\sigma$ of~\eqref{eq:root-crt} has $Y-\sigma\cdot c\in\alpha\mathbb Z\cap(-\alpha,\alpha)=\{0\}$, so $Y=\sigma\cdot c$.
			Conversely, for every $j$ one has
			\[
			(\sigma\cdot c)^2\equiv (\sigma_jc_j)^2=c_j^2\equiv\beta\pmod{Q_j},
			\]
			hence $(\sigma\cdot c)^2\equiv\beta\pmod\alpha$. If $|\sigma\cdot w|<2^{p+1}$, Claim~\ref{cl:grid-balance} gives $\sigma_{v+g+1}\sigma=\sigma(i)$ for some $1\le i\le4m+1$. Thus, $(\sigma\cdot c)^2=(3k_i+1)^2\le\beta$ by~\eqref{eq:grid-cutoff}. If $|\sigma\cdot w|\ge2^{p+1}$, \eqref{eq:grid-weights} gives
			\[
			\sigma\cdot w\equiv\sigma_{v+g+1}\equiv1\pmod2,
			\]
			so $|\sigma\cdot w|\ge2^{p+1}+1$. By~\eqref{eq:grid-rounding},
			\[
			|\sigma\cdot c|>\frac{3\gamma}{2^{p+1}}(|\sigma\cdot w|-1)\ge3\gamma>\sqrt\beta .\qedhere
			\]
		\end{claimproof}
		By the definition of $k_i$, $3k_i+1=(-1)^i\sigma(i)\cdot c$. For each $i$, $\{\pm\sigma(i)\cdot c\}\cap(1+3\mathbb Z)=\{3k_i+1\}$. Hence Claim~\ref{cl:grid-roots} with $Y=3k+1$ and Claim~\ref{cl:grid-balance} give the set identity of the lemma.
		\par By the bound $1/2<(\sigma(i)\cdot c)/(3\gamma)$ shown before~\eqref{eq:grid-order-error} and $|3k_i+1|=|\sigma(i)\cdot c|$, $|3k_{4m+1}+1|>3\gamma/2$. From $\alpha>9D^2$ and $p=35n+\lceil\log_2(6(m+1))\rceil$,
		\[
		(3\gamma)^2/\alpha=2^{2p+2}\alpha/D^2>8(m+1)^2\,2^{70n}>8.
		\]
		Thus, $(3k_{4m+1}+1)^2>2\alpha$. This completes~\eqref{eq:grid-integer-bounds}: the first condition was shown after~\eqref{eq:grid-outputs}, the second is~\eqref{eq:grid-outputs} with~\eqref{eq:grid-cutoff}, the third is $(-1)^i(3k_i+1)=\sigma(i)\cdot c>0$, the fourth is the strict decrease of $(3k_i+1)^2$ with $(3k_{4m+1}+1)^2>2\alpha$, the fifth is the display above, and the last is~\eqref{eq:grid-order-error}. Equation~\eqref{eq:grid-cutoff} and $\gamma<\alpha/3$ give $\beta<(3\gamma)^2<\alpha^2$.
		\begin{proofclaim}\label{cl:grid-modulus}$\max\{(v+g+\log_2 D)^2,q_{v+g+1},\log_2\alpha\}=O(n^4)$.\end{proofclaim}
		\begin{claimproof}
			Lemma~\ref{cl:grid-circuit} gives $g=O(n^2)$, including the $O(p)$ gates that copy the outputs. The wires are the $\lceil\log_2(4m+2)\rceil$ input bits and the $g$ gate outputs, so 
			\[
			v\le g+\lceil\log_2(4m+2)\rceil.
			\]
			From~\eqref{eq:grid-weights},
			\begin{equation}\label{eq:grid-weight-bits}
				\log_2D
				\le\log_2\!\left(1+2^{p+1}+(v+g+1)\big[2^{p+1}(4^g+6(4^g-1)/3)+2^{p+1}\big]\right)
				=O(n^2).
			\end{equation}
			Define $r=v+g+3$ and $K=2r\lceil\log_2(4r)\rceil$. For each prime $q\le2K$, the power of $q$ dividing $\binom{2K}{K}$ is at most $2K$, because, by Legendre's formula, its exponent is
			\begin{equation}\label{eq:binomial-prime-valuation}
				\sum_{j\ge1:\,q^j\le2K}\big(\lfloor2K/q^j\rfloor-2\lfloor K/q^j\rfloor\big)\le\lfloor\log_q(2K)\rfloor .
			\end{equation}
			Here $\log_2(2K)=\log_2(4r)+\log_2\lceil\log_2(4r)\rceil<K/r$. Let $\pi(2K)$ denote the number of primes $\le 2K$. By~\eqref{eq:binomial-prime-valuation},
			\begin{equation}\label{eq:grid-prime-count}
				(2K)^r<2^K\le\prod_{j=1}^K(1+K/j)=\binom{2K}{K}\le(2K)^{\pi(2K)} .
			\end{equation}
			Since $2K>1$,~\eqref{eq:grid-prime-count} gives $\pi(2K)>r=v+g+3$. Removing $2,3$ leaves $\pi(2K)-2\ge v+g+2$ primes, hence $q_{v+g+1}\le2K=O(n^2\log(2n))$.
			Since $\lceil\log_2(4r)\rceil\le2+r\le2r$, $K\le4r^2$. Each $Q_j\le3q_j(v+g+1)D\le24r^3D$. By~\eqref{eq:grid-weight-bits},
			\[
			\begin{aligned}
				\log_2\alpha&=\sum_{j=1}^{v+g+1}\log_2 Q_j\le r(5+3\log_2r+\log_2D)\\
				&\le4(r+\log_2D+1)^2=O(n^4).
			\end{aligned}\qedhere
			\]
		\end{claimproof}
		The primes $q_1,\ldots,q_{v+g+1}$ are found by trial division of the integers up to $q_{v+g+1}$, using at most $q_{v+g+1}^2$ divisions. Let \mbox{$Q_j^{(0)}=q_j^{e_j}$} be the value of $Q_j$ after step 1. Then
		\begin{equation}\label{eq:grid-power-search-bits}
			e_j\le\log_2 Q_j^{(0)}\le\log_2(3q_{v+g+1}(v+g+1)D)=O(n^2),
			\quad \sum_j\log_2Q_j^{(0)}=O(n^4).
		\end{equation}
		In~\eqref{eq:grid-exponent-choice}, test $e=0,1,\ldots,e_j$ in order; each test compares rationals whose denominators divide $\prod_jQ_j^{(0)}$. For each $j$, computing $c_j$ compares the three candidates $k_0-3,k_0,k_0+3$. For each $i$, evaluating the circuit of Lemma~\ref{cl:grid-circuit} on $i$ gives $\sigma(i)$. By~\eqref{eq:grid-rounding},
		\[
		|c_j|\le 3\gamma |w_j|/2^{p+1}+3\alpha/Q_j
		<\alpha(|w_j|+1)/D<\alpha .
		\]
		For $1\le u\le v+g+1$, $|\sum_{j=1}^u\sigma_j(i)c_j|\le u\alpha$. Since $\beta<\alpha^2$ and $\gamma=2^{p+1}\alpha/(3D)$, Claim~\ref{cl:grid-modulus} gives
		\begin{equation}\label{eq:grid-output-bit-lengths}
			\max\{\log_2((v+g+1)\alpha),\log_2\beta,p+1+\log_2\alpha,\log_2(3D)\}=O(n^4).
		\end{equation}
		Thus, the partial sums of $\sigma(i)\cdot c$, the division by $3$ in the definition of $k_i$, and~\eqref{eq:grid-outputs} take polynomial bit time.
	\end{proof}
	\newtheorem*{gridrestatement}{Lemma~\ref*{est:grid}\review{ ~(quantitative form)}}
	Here $n=n(\Phi)$ and $I_{\rm grid}=(1^n0,\Phi,m,\lambda)$ with $\lambda$ from~\eqref{eq:lambda}.
	\begin{gridrestatement}
		There exist polynomial-time maps $T_{\rm len},T_\zeta,T_{\rm grid},T_{\rm pair}$
		such that, for every closed quantified Boolean formula $\Phi$, taking
		$m=T_{\rm len}(\Phi)\in\mathbb Z_{\ge1}$, the following hold.
		\begin{enumerate}
			\item The triple
			$\bigl(\alpha(\Phi,m),\beta(\Phi,m),\gamma(\Phi,m)\bigr)
			=T_{\rm grid}(I_{\rm grid})\in\mathbb Z_{>0}^2\times\Q
			$
			is a grid for $I_{\rm grid}$ and the vector $(\zeta_i)_{i=1}^{4m+1}$ where $\zeta_i$ is the real number encoded by $T_\zeta(I_{\rm grid},i)$ as in Definition~\ref{def:translations}, for $1\leq i \leq 4m+1$.
			\item For each $i\in\{1,\ldots,4m+1\}$, the pair
			$
			\bigl(k_i(\Phi,m),\ell_i(\Phi,m)\bigr)
			=T_{\rm pair}(I_{\rm grid},i)\in\mathbb Z^2
			$
			satisfies:
			\begin{itemize}
				\item $(3k_i+1)^2+\alpha\ell_i=\beta$ and $0\le\ell_i\le\beta/\alpha$.
				\item $\bigl|\{(k,\ell)\in\mathbb Z^2:(3k+1)^2+\alpha\ell=\beta,\
				0\le\ell<\ell_i\}\bigr|=i-1$.
			\end{itemize}
		\end{enumerate}
		
		In addition, the triple has $O(n^4)$ bits, $\ell_1=2$, $\beta<(3\gamma)^2<\alpha^2$, $(3\gamma)^2/\alpha>8(m+1)^2 2^{70n}$, and $0<\zeta_i<(m+1)(\sqrt{1+\theta}+\sqrt{1+1/\theta})$ for $1\le i\le4m+1$.
	\end{gridrestatement}
	
	\begin{proof}
		Use $T_{\rm len}$ from Lemma~\ref{lm:word} and $T_\zeta$ from Definition~\ref{def:translations}. Claim~\ref{cl:grid-spacing} gives
		\[
		0<\zeta_1\le\zeta_i\le\zeta_{4m+1}<(m+1)(\sqrt{1+\theta}+\sqrt{1+1/\theta}).
		\]
		Take $T_{\rm grid}$ and $k_i$ from Lemma~\ref{cl:grid-integer-output} and set
		\begin{equation}\label{eq:grid-decoded-pair}
			T_{\rm pair}(I_{\rm grid},i)=(k_i,\ell_i)
			=\left(k_i,\frac{\beta-(3k_i+1)^2}{\alpha}\right).
		\end{equation}
		For $k\in\mathbb Z$, $(\beta-(3k+1)^2)/\alpha\in\mathbb Z_{\ge0}$ iff $(3k+1)^2\le\beta$ and $(3k+1)^2\equiv\beta\pmod\alpha$. Lemma~\ref{cl:grid-integer-output} identifies the set of such $k$ with $\{k_i:1\le i\le4m+1\}$. Equation~\eqref{eq:grid-integer-bounds} gives
		\begin{equation*}
			\ell_1=(\beta-(3k_1+1)^2)/\alpha=2.
		\end{equation*}
		By the fourth condition of~\eqref{eq:grid-integer-bounds}, for $1\le i\le4m$,
		\begin{equation*}
			\ell_{i+1}-\ell_i=((3k_i+1)^2-(3k_{i+1}+1)^2)/\alpha>0.
		\end{equation*}
		By the same condition, for $1\le i\le4m+1$,
		\begin{equation*}
			\beta/\alpha-\ell_i=(3k_i+1)^2/\alpha>2 .
		\end{equation*}
		By~\eqref{eq:grid-decoded-pair}, this identification and the strict increase of $\ell_i$,
		\begin{equation}\label{eq:grid-rank}
			\{(k,\ell)\in\mathbb Z^2:(3k+1)^2+\alpha\ell=\beta,\ 0\le\ell<\ell_i\}
			=\{(k_j,\ell_j):1\le j<i\}.
		\end{equation}
		Its cardinality is $i-1$. By~\eqref{eq:grid-integer-bounds}, $k_i<0\iff(-1)^i<0$ and~\eqref{eq:grid2} holds. With $2^{21n}<\gamma<\alpha/3$ from~\eqref{eq:grid-integer-bounds}, with~\eqref{eq:grid1} from the set identity of Lemma~\ref{cl:grid-integer-output} and~\eqref{eq:grid-decoded-pair}, and with $\ell_1=2$, $\ell_i<\ell_{i+1}$ and $\ell_i<\beta/\alpha-2$ shown above, these are the four conditions of Definition~\ref{def:grid}. Lemma~\ref{cl:grid-integer-output} gives the stated inequalities for $\alpha,\beta,\gamma$ and the $O(n^4)$-bit length. The exact division in~\eqref{eq:grid-decoded-pair} therefore takes polynomial bit time.
	\end{proof}
	
	\section[Proof of Lemma~\ref*{cl:orb-passage}]{Proof of Lemma~\ref{cl:orb-passage}}\label{app:orbital-estimates}
	Subsections~\ref{app:launch}, \ref{app:kepler}, and~\ref{app:passage} prove Lemmas~\ref{cl:elliptic-complete}, \ref{lm:rounded-launch}, and~\ref{cl:orb-passage}, respectively.
	\subsection[Proof of Lemma~\ref*{cl:elliptic-complete}]{Proof of Lemma~\ref{cl:elliptic-complete}}\label{app:launch}
	Fix a closed formula $\Phi$. Use $n=n(\Phi)$, $m=T_{\rm len}(\Phi)$ and $I_{\rm grid}$ from \review{the quantitative form of Lemma~\ref{est:grid} in Appendix~\ref{app:grid-proof}}. Take $(\alpha,\beta,\gamma)=T_{\rm grid}(I_{\rm grid})$ and $(k_i,\ell_i)=T_{\rm pair}(I_{\rm grid},i)$ for \mbox{$1\le i\le4m+1$}. We omit the argument $\Phi$ below. Set
	$
	\ell_0=\frac{\beta-9\gamma^2}{\alpha}.
	$
	Define
	\begin{equation*}
		\omega=\frac{\alpha(m+1)(\sqrt{1+\theta}+\sqrt{1+1/\theta})}{9\gamma^2\cdot2^{-21n}}.
	\end{equation*}
	All estimates are uniform over closed formulas $\Phi$ with $n(\Phi)=n$ and over all indices quantified in the claim or lemma being proved. Here $f=o(g)$ for $g>0$ means that for each $\varepsilon>0$ there is an integer $N$ such that $|f|\le\varepsilon g$ for every $n\ge N$. The notation $f\asymp g$ means that $cg\le f\le Cg$ for absolute $c,C>0$ and every sufficiently large integer $n$. Unindexed constants $c,C,C'$ in estimates are positive and independent of $\Phi$ and of all indices. Their values may change between bounds. For $H>1$, $f=H^{o(1)}$ means $f>0$ and $\log f=o(\log H)$. Choose $n_0$ to satisfy all the lower bounds on $n$ in the proof.
	
	Fix $1\le i\le4m+1$.
	\begin{claim}\label{cl:return-clock}$\big(|\omega(\ell_i-\ell_0)-\zeta_i|,\ \big||k_i|/\gamma-1\big|\big)\in[0,2^{-14n}]\times[0,3\cdot2^{-21n})$.\end{claim}
	\begin{claimproof}
		By~\eqref{eq:grid1}, the definitions of $\ell_0$ and $\omega$, and~\eqref{eq:grid2},
		\begin{equation*}
			\omega(\ell_i-\ell_0)
			=\frac{(m+1)(\sqrt{1+\theta}+\sqrt{1+1/\theta})}{2^{-21n}}
			\left(1-\frac{(3k_i+1)^2}{9\gamma^2}\right)\in[\zeta_i-2^{-14n},\zeta_i+2^{-14n}].
		\end{equation*}
		Multiply the bound on $\omega(\ell_i-\ell_0)$ by $2^{-21n}/((m+1)(\sqrt{1+\theta}+\sqrt{1+1/\theta}))$. Since $$0<\zeta_i<(m+1)(\sqrt{1+\theta}+\sqrt{1+1/\theta})$$ by the quantitative form of Lemma~\ref{est:grid},
		\begin{equation*}
			\left|1-\frac{(3k_i+1)^2}{9\gamma^2}\right|
			\le\frac{2^{-21n}(\zeta_i+2^{-14n})}{(m+1)(\sqrt{1+\theta}+\sqrt{1+1/\theta})}
			<2^{-21n}\left(1+\frac{2^{-14n}}{m+1}\right)<2\cdot2^{-21n}.
		\end{equation*}
		Since $\bigl||k_i|-|3k_i+1|/3\bigr|\le1/3$, $y-1=(y^2-1)/(y+1)$ for $y=|3k_i+1|/(3\gamma)$, and $\gamma>2^{21n}$,
		\begin{equation*}
			\left|\frac{|k_i|}{\gamma}-1\right|\le\frac1{3\gamma}
			+\frac{|(3k_i+1)^2/(9\gamma^2)-1|}{1+|3k_i+1|/(3\gamma)}
			< 2^{-21n}/3+2\cdot2^{-21n}<3\cdot2^{-21n} .\qedhere
		\end{equation*}
	\end{claimproof}
	By $(3\gamma)^2/\alpha>8(m+1)^2\,2^{70n}$ from the quantitative form of Lemma~\ref{est:grid} and $\sqrt{1+\theta}+\sqrt{1+1/\theta}<3$ (as $1<\theta<11/10$),
	\[
	0<\omega<\frac{3(m+1)2^{21n}}{8(m+1)^2\,2^{70n}}<2^{-14n}.
	\]
	For the integer $b=\lceil\log_2\alpha\rceil$, compute $s_b$ as follows.
	\begin{enumerate}
		\item $(v,s_b)\leftarrow(b,0)$.
		\item While $v>1$, set $(v,s_b)\leftarrow(\lceil\log_2v\rceil,s_b+1)$.
	\end{enumerate}
	Define
	$
	\xi=2^{-b s_b}.
	$
	Define also
	$
	H=2^{b s_b^2}.
	$
	By the quantitative form of Lemma~\ref{est:grid},
	\begin{equation*}
		\beta<(3\gamma)^2<\alpha^2.
	\end{equation*}
	The bound $(3\gamma)^2/\alpha>8(m+1)^2\,2^{70n}$ of the same lemma and $\gamma<\alpha$ give
	\begin{equation*}
		m+1<3\gamma/(\sqrt{8\alpha}\,2^{35n})<\gamma<\alpha.
	\end{equation*}
	Since $2^{21n}<\gamma<\alpha$ by Definition~\ref{def:grid} and $\alpha\le2^b$ by the definition of $b$,
	\begin{equation*}
		b>\log_2\gamma>21n.
	\end{equation*}
	Let $\exp_2(t)=2^t$ and let $\exp_2^{\circ j}$ denote its $j$-fold composition, with $\exp_2^{\circ0}(t)=t$. Since $s_1=0$ and $s_b=1+s_{\lceil\log_2b\rceil}$ for $b\ge2$, induction on $j\ge0$ gives, for $b\ge2$,
	\begin{equation}\label{eq:iteration-cutoff}
		s_b\le j+1\iff s_{\lceil\log_2b\rceil}\le j
		\iff\lceil\log_2b\rceil\le\exp_2^{\circ j}(1)
		\iff b\le\exp_2^{\circ(j+1)}(1).
	\end{equation}
	Since $b\ge2$ and $\lceil\log_2v\rceil\le v-1$ for $v\ge2$, the loop defining $s_b$ reaches $\lceil\log_2b\rceil$ after one step and then takes at most $\lceil\log_2b\rceil-1$ further steps, hence
	
	\begin{equation*}
		1\le s_b\le 1+(\lceil\log_2 b\rceil-1)=\lceil\log_2 b\rceil.
	\end{equation*}
	For each fixed integer $j\ge0$, $b>\exp_2^{\circ j}(1)$ for all sufficiently large $n$ because $b>21n$, so~\eqref{eq:iteration-cutoff} gives $s_b>j$. Hence,
	$
	s_b\to\infty.
	$
	Since $s_b\le b$,
	\begin{equation*}
		\log_2(1+bs_b^2)\le\log_2(1+b^3)=o(b).
	\end{equation*}
	Fix $C,j,v>0$. For $b\ge2$, $1+bs_b^2\le1+b^3\le2^{3b}$. Once $s_b\ge2(C+3j+v)$,
	\begin{equation}\label{eq:scale-decay}
		2^{Cb}(1+\log_2 H)^j\sqrt{\xi}
		\le 2^{b(C+3j-s_b/2)}\le2^{-bv}\longrightarrow0.
	\end{equation}
	Since $\ell_{i+1}-\ell_i\in\mathbb Z_{>0}$ for $1\le i\le4m$ by Definition~\ref{def:grid} and $8\gamma<8\cdot2^b\le2^{bs_b^2}=H$ (as $s_b\ge2$ for $b\ge3$), Claim~\ref{cl:return-clock} gives
	\begin{equation}\label{eq:return-order}
		(2H+1)(\ell_{i+1}-\ell_i)+2(k_{i+1}-k_i)\ge2H+1-4(1+3\cdot2^{-21n})\gamma>0 .
	\end{equation}
	Use the Euclidean norm on vectors, $|x|$ on scalars, and $\|A\|=\sup_{\|v_1\|=\cdots=\|v_j\|=1}\|A[v_1,\ldots,v_j]\|$ on $j$-linear maps. In Appendices~\ref{app:orbital-estimates}--\ref{app:return-proof},  $P$ denotes $\xi^{-C}=H^{C/s_b}$, with a separate absolute $C>0$ at each use. If a bound $\xi^{-C}$ is derived from assumed bounds $\xi^{-C_1},\ldots,\xi^{-C_k}$, the quantifier order is $\forall C_1,\ldots,C_k>0\ \exists C>0,\ n_0\in\mathbb N\ \forall n\ge n_0$. For $0<\xi<1$,
	\[
	\big(\max(\xi^{-a},\xi^{-b'}),\,\xi^{-a}\xi^{-b'}\big)
	=\big(\xi^{-\max(a,b')},\,\xi^{-(a+b')}\big)\quad(a,b'>0).
	\]
	For fixed $j,a,\varepsilon>0$, $s_b\ge Cj/\varepsilon$ implies $P^jH^{-a}=H^{-a+Cj/s_b}\le H^{-a+\varepsilon}$. If $s_b\ge C+1$, then $P/H=\xi^{s_b-C}\le\xi\le\sqrt{\xi}/2$.
	A factor $2^{O(b)}$ is at most $2^{Cb}$ for an absolute $C$.
	
	Since $b>21n\ge4431>16=\exp_2^{\circ3}(1)$, $s_b\ge4$ and $\sqrt{\xi}<2^{-42n}$. More generally, for real $r>0$ and $s_b\ge 2(r+1)/3$, $\sqrt{\xi}/2^{-7rn}=2^{7rn-bs_b/2}\le2^{-7n}$. Let $h\in(0,1)$ be the solution of the first equation below, which is unique by the paragraph after~\eqref{eq:return-launch}, and define $d,W,\mu$ by the other three equations.
	\begin{subequations}\label{eq:return-launch}
		\begin{equation}
			9\alpha\gamma h^2\sqrt{2-h^2}=\xi^2.
		\end{equation}
		\begin{equation}
			d=\frac{(1+H^{-1})^{2/3}-1}{2-h^2(1+H^{-1})^{2/3}}.
		\end{equation}
		\begin{equation}
			W=\frac{d}{18h^2}\left(\frac{2\pi}{2H+1}\right)^2.
		\end{equation}
		\begin{equation}
			\mu=\frac{\pi dW(\alpha+\xi\omega)}{2h(2H+1)}.
		\end{equation}
	\end{subequations}
	On $[0,1]$, $h^2\sqrt{2-h^2}$ increases from $0$ to $1$ with derivative
	$h(4-3h^2)/\sqrt{2-h^2}>0$ on $(0,1)$. Thus, $\xi^2/(9\alpha\gamma)\in(0,1)$ has a unique preimage. For a rational $x\in[0,1]$, this monotonicity gives $x\le h\iff9\alpha\gamma x^2\sqrt{2-x^2}\le\xi^2$, and squaring the nonnegative sides gives
	\begin{equation}\label{eq:launch-height-test}
		x\le h\quad\Longleftrightarrow\quad
		81\alpha^2\gamma^2x^4(2-x^2)\le\xi^4 .
	\end{equation}
	For an integer $q\ge1$, compute an interval containing $h$.
	\begin{enumerate}
		\item $(l,r)\leftarrow(0,1)$.
		\item For $j=1,\ldots,q$, set $z\leftarrow(l+r)/2$. If $81\alpha^2\gamma^2z^4(2-z^2)\le\xi^4$, set $l\leftarrow z$. Otherwise set $r\leftarrow z$.
		\item Return $[l,r]$.
	\end{enumerate}
	By~\eqref{eq:launch-height-test}, each step preserves $l\le h\le r$ and halves $r-l$. After $q$ steps, $r-l=2^{-q}$. After multiplication by the denominators of $z^6$, $\gamma^2$ and $\xi^4$, each test compares integers of $O(q+\log_2 H)$ bits.
	Since $b>21n$ and $n\ge211$, $H\ge64$ and $h<\xi\le 1/64$. The first equation in~\eqref{eq:return-launch} gives
	\begin{equation*}
		\frac{\xi^2}{9\sqrt2\,\alpha\gamma}\le h^2\le\frac{\xi^2}{9\alpha\gamma}.
	\end{equation*}
	For $1\le x\le1+1/H$ it holds that
	$
	\frac12\le\frac{2}{3x^{1/3}}\le\frac23 .
	$
	Since $1\le2-h^2(1+1/H)^{2/3}\le2$, the mean value theorem for $x\mapsto x^{2/3}$ on $[1,1+1/H]$ and the second equation in~\eqref{eq:return-launch} give
	$
	\frac1{4H}\le d\le\frac1H.
	$
	Since $2/H\le2\pi/(2H+1)\le4/H$, the third equation in~\eqref{eq:return-launch} and the bounds on $d$ give
	\begin{equation*}
		\frac1{18H^3h^2}\le W\le\frac1{H^3h^2}.
	\end{equation*}
	Since $\alpha\le\alpha+\xi\omega\le2\alpha$ and $1/(2H)\le\pi/(2(2H+1))\le1/H$, the fourth equation in~\eqref{eq:return-launch} and the bounds on $d$ and $W$ give
	\begin{equation*}
		\frac{\alpha}{144H^5h^3}\le \mu\le\frac{2\alpha}{H^5h^3}.
	\end{equation*}
	Since $1-\sqrt{1-h^2}=h^2/(1+\sqrt{1-h^2})$ and $0<h<1$,
	\begin{equation*}
		h^2/2\le1-\sqrt{1-h^2}\le h^2.
	\end{equation*}
	The first, third and fourth equations in~\eqref{eq:return-launch} give
	\begin{equation}\label{eq:mass-gap-ratio}
		\frac{\mu h\gamma}{HW^2\xi^2}
		=\frac{(2+1/H)(1+\xi\omega/\alpha)}{4\pi\sqrt{2-h^2}}\in[1/(2\pi\sqrt2),1].
	\end{equation}
	Here $H\ge64$, $h<1$ and $0<\xi\omega/\alpha<1$. Since $h^2\ge\xi^2/(9\sqrt2\,\alpha\gamma)$ and $\alpha,\gamma\le2^b$,
	\[
	\log_2(1/h)\le bs_b+b+2\le 2bs_b.
	\]
	In particular $h^{-1}\le\xi^{-2}$.
	For $x=(x_1,x_2),v=(v_1,v_2)\in\R^2$ define $x^\perp=(-x_2,x_1)$ and \mbox{$x\times v=x_1v_2-x_2v_1$}. For $u\in\R$, let $n(u)=(\cos u,\sin u)$ and $n^\prime(u)=(-\sin u,\cos u)$. Along a continuous path $x(t)\ne0$, $\arg x(t)$ denotes a continuous angle satisfying $n(\arg x(t))=x(t)/\|x(t)\|_2$. Two such continuous angles on an interval differ by a constant in $2\pi\mathbb Z$. Define $g(x)=x/\|x\|^3$ for $0\ne x\in\mathbb R^2$. For $\|x-y\|\le\|x\|/2$, every $x+t(y-x)$, $0\le t\le1$, has norm at least $\|x\|/2$. For $z\ne0$, $Dg(z)=(I_2-3zz^\top/\|z\|^2)/\|z\|^3$, so $\|Dg(z)\|=2/\|z\|^3$. Integration along the segment gives
	\begin{equation}\label{eq:gravity-difference}
		\|g(y)-g(x)\|\le16\|y-x\|/\|x\|^3 .
	\end{equation}
	For $v\in\R$ define $r_1(v),r_2(v)>0$ by
	\[
	r_1(v)^{-1}=(1+\sqrt{1-h^2}\cos v)/h^2 .
	\]
	Also,
	\[
	r_2(v)^{-1}=r_1(v)^{-1}+d(1-\cos(v-\pi/2)).
	\]
	For each $\sigma\in\{-1,1\}$ let $\vartheta_\sigma$ solve
	\[
	(H+1)\int_{\pi/2}^{\vartheta_\sigma}\left(r_1(v)^2/h+\sqrt{h^{-2}+d}\,r_2(v)^2\right)\,dv=-2\pi(\sigma\gamma+1/3).
	\]
	The integrand $r_1^2/h+r_2^2\sqrt{h^{-2}+d}$ is continuous, positive and $2\pi$-periodic. Its minimum $c$ on $[0,2\pi]$ is positive. For $u<v$,
	\begin{equation}\label{eq:launch-ray-invert}
		\int_u^v\big(r_1(w)^2/h+r_2(w)^2\sqrt{h^{-2}+d}\big)\,dw\ge c(v-u).
	\end{equation}
	Thus, $\vartheta\mapsto\int_{\pi/2}^{\vartheta}\big(r_1(v)^2/h+\sqrt{h^{-2}+d}\,r_2(v)^2\big)\,dv$ is an increasing bijection of $\mathbb R$, so each $\vartheta_\sigma$ exists and is unique. Since $\gamma>1/3$, the right sides satisfy $-2\pi(\gamma+1/3)<0<-2\pi(-\gamma+1/3)$, giving $\vartheta_+<\pi/2<\vartheta_-$. For $v\in\mathbb R$ define
	\begin{equation}\label{eq:modified-profile}
		R(v)=r_2(v)+W\beta+W\xi\left(1+\omega\ell_0
		-(2-2^{-7n})\frac{v-\vartheta_-}{\vartheta_+-\vartheta_-}\right).
	\end{equation}
	At $v=\pi/2$, $(v-\vartheta_-)/(\vartheta_+-\vartheta_-)\in(0,1)$ and $r_2(\pi/2)=h^2$. Use $\beta<\alpha^2$, $|\ell_0|<(\alpha^2+\alpha^2)/\alpha=2\alpha$, $\omega<1$, $W\le H^{-3}h^{-2}$ and $h^{-4}\le162\alpha^2\gamma^2/\xi^4$. Since $b>21n$ gives $s_b\ge3$,
	\begin{equation}\label{eq:launch-radius-positive}
		\frac{|R(\pi/2)-h^2|}{h^2}\le\frac{4\alpha^2}{H^3h^4}
		\le648\,2^{b(6+4s_b-3s_b^2)}<1/2 .
	\end{equation}
	For $\kappa>0$, $x\in\mathbb R^2\setminus\{0\}$ and $v\in\mathbb R^2$, define
	\begin{equation}\label{eq:kepler-specific-energy}
		\mathcal E_\kappa(x,v)=\tfrac12\|v\|_2^2-\kappa/\|x\|_2 .
	\end{equation}
	For a twice differentiable path $x(t)\ne0$,
	\[
	\frac{d}{dt}\mathcal E_\kappa(x,\dot x)
	=\dot x\cdot\bigl(\ddot x+\kappa x/\|x\|_2^3\bigr).
	\]
	Let $J$ be the maximal time interval of a solution of~\eqref{eq:motion} or $\ddot x=-\kappa g(x)$, $\kappa>0$ (the Kepler equation). Let $[a,b)\subset J$, $a<b<\infty$. Suppose each pair distance in~\eqref{eq:motion}, or $\|x\|$ in the Kepler equation, is at least $\varepsilon>0$ there.
	\begin{claim}\label{cl:collision-continuation}$b\in J$.\end{claim}
	\begin{claimproof}
		Each position $z$ satisfies $\|\ddot z\|\le A$, where $A=\varepsilon^{-2}\sum_{i=1}^3m_i$ or $A=\kappa\varepsilon^{-2}$, respectively. For $a\le s<t<b$, integration gives
		\begin{equation}\label{eq:collision-state-cauchy}
			\max\left\{\frac{\|\dot z(t)-\dot z(s)\|}{A},\frac{\|z(t)-z(s)\|}{\|\dot z(a)\|+A(b-a)}\right\}\le t-s .
		\end{equation}
		For~\eqref{eq:motion}, set $Z=(x_i,\dot x_i)_{i=1}^3$ and
		\[
		F(Z)=\left(\dot x_i,\sum_{\substack{1\le j\le3\\j\ne i}}m_j g(x_j-x_i)\right)_{i=1}^3.
		\]
		For the Kepler equation, set $Z=(x,\dot x)$ and $F(Z)=(\dot x,-\kappa g(x))$.
		By~\eqref{eq:collision-state-cauchy}, $Z_b=\lim_{t\uparrow b}Z(t)$ exists. At $Z_b$ each pair distance, respectively $\|x\|$, is $\ge\varepsilon$, so $F$ is smooth near $Z_b$ and
		\begin{equation}\label{eq:endpoint-integral}
			Z_b=Z(a)+\lim_{t\uparrow b}\int_a^t F(Z(s))\,ds
			=Z(a)+\int_a^b F(Z(s))\,ds .
		\end{equation}
		Local existence gives a solution on $[b,b+\eta)$ for some $\eta>0$ with value $Z_b$ at $b$; let $Z$ denote it there. By~\eqref{eq:endpoint-integral}, for $b\le t<b+\eta$,
		\[
		Z(t)=Z_b+\int_b^t F(Z(s))\,ds=Z(a)+\int_a^t F(Z(s))\,ds .
		\]
		Thus, $Z'=F(Z)$ also at $b$, so $b\in J$.
	\end{claimproof}
	For a left endpoint apply the claim to $t\mapsto z(-t)$.
	For $\kappa>0$ and $t_r\in\mathbb R$, take initial data \mbox{$x(t_r)\in\mathbb R^2\setminus\{0\}$} and $\dot x(t_r)\in\mathbb R^2$ with $E=\mathcal E_\kappa(x(t_r),\dot x(t_r))<0$ and $L=x(t_r)\times\dot x(t_r)\ne0$. Let $J$ be the maximal interval of their solution of $\ddot x=-\kappa g(x)$. The functions $t\mapsto\mathcal E_\kappa(x(t),\dot x(t))$ and $t\mapsto x(t)\times\dot x(t)$ are constant on $J$, with values $E$ and $L$, since $(d/dt)\mathcal E_\kappa=0$ and $\dot L=-\kappa x\times g(x)=0$.
	\begin{technicallemma}\label{cl:elliptic-complete}$J=\mathbb R\ \land\ (\forall t\in J,\ L^2/(2\kappa)\le\|x(t)\|\le-\kappa/E)$.\end{technicallemma}
	\begin{proof}
		For $t\in J$, $|L|\le\|x\|\|\dot x\|$, $\mathcal E_\kappa(x,\dot x)=E$ and $E<0$ give
		\begin{subequations}\label{eq:supp-kepler-annulus}
			\begin{equation}
				L^2\le\|x\|^2\|\dot x\|^2=2E\|x\|^2+2\kappa\|x\|<2\kappa\|x\|.
			\end{equation}
			For the upper bound,
			\begin{equation}
				0\le\tfrac12\|\dot x\|^2=E+\kappa/\|x\|\implies\|x\|\le-\kappa/E.
			\end{equation}
		\end{subequations}
		By~\eqref{eq:supp-kepler-annulus}, $\inf_{t\in J}\|x(t)\|\ge L^2/(2\kappa)>0$. Claim~\ref{cl:collision-continuation} with $\varepsilon=L^2/(2\kappa)$, applied to $x(t)$ and to $x(-t)$, shows that $J$ has no finite endpoint.
	\end{proof}
	For the functions $r_1,r_2,R$, a prime denotes differentiation with respect to the argument. Up to the definition of the modified orbit below, $R=R(\pi/2)$, $R'=R'(\pi/2)$, and $v=(v_x,v_y)\in\mathbb R^2$ is the velocity defined next. By~\eqref{eq:launch-radius-positive}, $0<R<2h^2<1/2$, so $2/R-(1+H^{-1})^{2/3}>0$. Set
	\begin{equation*}
		v=(R,-R')\sqrt{\frac{2/R-(1+H^{-1})^{2/3}}{R^2+(R')^2}}.
	\end{equation*}
	Then $\|v\|_2^2=2/R-(1+H^{-1})^{2/3}$, so
	\begin{equation*}
		\frac{\|v\|_2^2}{2}-\frac1R=-\frac{(1+H^{-1})^{2/3}}2.
	\end{equation*}
	Let $x$ solve $\ddot x=-g(x)$ with state $((0,R),v)$ at time $t=1-2\pi/(3(H+1))$. At that time $(d/dt)\|x\|=v_y$ and $(d/dt)\arg x=((0,R)\times v)/R^2=-v_x/R$, so the derivative of $\|x\|$ with respect to $\arg x$ at $\arg x=\pi/2$ is
	\begin{equation*}
		-R\,v_y/v_x=R'.
	\end{equation*}
	Since $\mathcal E_1((0,R),v)<0$ and $(0,R)\times v=-Rv_x<0$, Lemma~\ref{cl:elliptic-complete} gives $x$ on $\mathbb R$, in particular its state at time zero. We call $x$ the modified orbit.
	For $v\in\mathbb R$ define
	\begin{subequations}\label{eq:reference-clocks}
		\begin{equation}
			M_1(v)=h^{-1}\int_{\pi/2}^{v}r_1(u)^2\,du.
		\end{equation}
		\begin{equation}
			M_2(v)=(1+H^{-1})\sqrt{h^{-2}+d}\int_{\pi/2}^{v}r_2(u)^2\,du.
		\end{equation}
	\end{subequations}
	For $i=1,2$, set $c_i=\min_{[0,2\pi]}M_i'>0$ by~\eqref{eq:reference-clocks}. Then $M_i(v)-M_i(u)\ge c_i(v-u)$ for $u<v$, so $M_i$ increases onto $\mathbb R$. For $t\in\mathbb R$ set
	\begin{subequations}\label{eq:reference-paths}
		\begin{equation}
			\varphi_1(t)=M_1^{-1}(t-1).
		\end{equation}
		\begin{equation}
			\varphi_2(t)=M_2^{-1}\big(-(1+H^{-1})(t-1)-2\pi/(3H)\big).
		\end{equation}
		\begin{equation}
			y_i(t)=r_i(\varphi_i(t))n(\varphi_i(t))\quad(i=1,2).
		\end{equation}
	\end{subequations}
	The unrounded state at time zero is $(y_1(0),\dot y_1(0))$ for body~1 and the state at time zero of the modified orbit for body~2.
	For each of the eight coordinates $z$ of these two states and for $z=\mu$, compute a rational interval $[l,u]$ containing $z$ with $u-l\le H^{-6}$.
	Define $\widetilde z=H^{-6}\lceil H^6(l+u)/2-1/2\rceil$. Then
	\begin{equation}\label{eq:round-launch-coordinate}
		|\widetilde z-z|\le|\widetilde z-(l+u)/2|+|(l+u)/2-z|
		\le (H^{-6}+u-l)/2\le H^{-6}.
	\end{equation}
	Denote the values $\widetilde z$ for $z=\mu$ and for the coordinates of the two states by $\widetilde m_2$ and $(\widetilde x_i(0),\dot{\widetilde x}_i(0))_{i=1,2}$. Set
	$\widetilde m_1=H^{-6}$, $\widetilde m_3=1$, $\widetilde x_3(0)=\dot{\widetilde x}_3(0)=0$.
	
	By~\eqref{eq:round-launch-coordinate}, $\mu\ge\alpha/(144H^5h^3)$ and $h<1/64$, $|\widetilde m_2/\mu-1|\le144h^3/(\alpha H)\le1/H<1$. Thus, $\widetilde m_2>0$.
	\subsection[Proof of Lemma~\ref*{lm:rounded-launch}]{Proof of Lemma~\ref{lm:rounded-launch}}\label{app:kepler}
	For $x,w\in\mathbb R^2$ with $x\ne0$, define $L=x\times w$ and $e_{\rm vec}=-Lw^\perp-x/\|x\|$. The identity $w^\perp\cdot x=-L$ gives
	\begin{subequations}\label{eq:kepler-vector}
		\begin{equation}
			e_{\rm vec}\cdot x=L^2-\|x\|.
		\end{equation}
		Expanding $\|-Lw^\perp-x/\|x\|\|^2$ gives
		\begin{equation}
			\|e_{\rm vec}\|^2=1+L^2\|w\|^2-2L^2/\|x\|=1+2L^2\mathcal E_1(x,w).
		\end{equation}
	\end{subequations}
	Let $\ddot x=-g(x)$ with $\mathcal E_1(x(0),\dot x(0))<0$ and $x(0)\times\dot x(0)\ne0$. Lemma~\ref{cl:elliptic-complete} gives its solution on $\mathbb R$. Define $\rho(t)=\|x(t)\|$ and evaluate $L(t),e_{\rm vec}(t)$ at $(x(t),\dot x(t))$.
	\begin{claim}\label{cl:orb-elements}$\forall t\in\mathbb R,\ (L(t),e_{\rm vec}(t))=(L(0),e_{\rm vec}(0))$.\end{claim}
	\begin{claimproof}
		Since $\dot L=x\times(-x/\rho^3)=0$ and $\rho^2\dot x=(x\cdot\dot x)x+Lx^\perp$,
		\begin{equation}
			\dot e_{\rm vec}=\big(Lx^\perp+x(x\cdot\dot x)-\rho^2\dot x\big)/\rho^3=0.\qedhere
		\end{equation}
	\end{claimproof}
	With $v(t)=\arg x(t)$ and $x=\rho n(v)$, taking $x\times\dot x$ gives $\dot v=L/\rho^2$. For a function along this orbit, a prime denotes $d/dv=(\rho^2/L)\,d/dt$. By Claim~\ref{cl:orb-elements}, we write $L$ and $e_{\rm vec}$ without the argument $t$. Equation~\eqref{eq:kepler-vector} and Claim~\ref{cl:orb-elements} give
	\begin{equation}\label{eq:unit-conic}
		\rho(t)^{-1}=L^{-2}\big(1+e_{\rm vec}\cdot n(v(t))\big).
	\end{equation}
	Let $e=\|e_{\rm vec}\|<1$ by~\eqref{eq:kepler-vector} and $a=L^2/(1-e^2)$; we call $e$ the eccentricity and $a$ the semimajor axis. Let $p=e_{\rm vec}/e$ if $e>0$, and let $p$ be any unit vector if $e=0$. Up to~\eqref{eq:supp-kepler-areal-rate}, $(x)_1=x\cdot p$ and $(x)_2=x\cdot p^\perp$. By~\eqref{eq:kepler-vector}, $\rho=L^2-e(x)_1$, so squaring $\rho$ gives
	\begin{equation}\label{eq:ellipse-axes}
		\left(\frac{(x)_1}{a}+e\right)^2+\frac{(x)_2^2}{a^2(1-e^2)}=1 .
	\end{equation}
	Let $u$ be a continuous angle with $(\cos u,\sin u)=((x)_1/a+e,(x)_2/(a\sqrt{1-e^2}))$ and set 
	\[
	M=u-e\sin u.
	\]
	
	\begin{claim}\label{cl:kepler-rates}$\forall t\in\mathbb R,\ (\dot M(t),\|\dot x(t)\|^2)=(\operatorname{sgn}(L)a^{-3/2},\,2/\rho(t)-1/a)$.\end{claim}
	\begin{claimproof}
		Substitute $((x)_1,(x)_2)=a(\cos u-e,\sqrt{1-e^2}\sin u)$, from the definition of $u$, into $L=x\times\dot x$.
		\begin{equation}\label{eq:supp-kepler-areal-rate}
			L=a^2\sqrt{1-e^2}(1-e\cos u)\dot u=a^{3/2}|L|\dot M
			\implies\dot M=\operatorname{sgn}(L)a^{-3/2}.
		\end{equation}
		By~\eqref{eq:kepler-vector}, $\|\dot x\|^2-2/\rho=2\mathcal E_1=(e^2-1)/L^2=-1/a$.
	\end{claimproof}
	
	Let $(p,p^\perp)$ be the matrix with columns $p$ and $p^\perp$. In the standard basis,~\eqref{eq:ellipse-axes} and the definition of $u$ give
	\begin{subequations}\label{eq:kepler-state}
		\begin{equation}
			x=a(p,p^\perp)\binom{\cos u-e}{\sqrt{1-e^2}\sin u}.
		\end{equation}
		Differentiate using $(1-e\cos u)\dot u=\operatorname{sgn}(L)a^{-3/2}$ from Claim~\ref{cl:kepler-rates}.
		\begin{equation}
			\dot x=\frac{\operatorname{sgn}(L)(p,p^\perp)}{\sqrt a(1-e\cos u)}
			\binom{-\sin u}{\sqrt{1-e^2}\cos u}.
		\end{equation}
	\end{subequations}
	For $\kappa>0$ and $\ddot x=-\kappa g(x)$ with $\mathcal E_\kappa(x,\dot x)<0$ and $L=x\times\dot x\ne0$, define $y(t')=x(t'/\sqrt\kappa)$. At $t'=\sqrt\kappa\,t$, $y'=\dot x/\sqrt\kappa$ and $y''=-g(y)$. Substitution gives $(\mathcal E_1(y,y'),y\times y')=(\mathcal E_\kappa(x,\dot x)/\kappa,L/\sqrt\kappa)$.
	Let $\rho(v)$ be $\|x\|$ as a function of $v=\arg x$ and $w_r=\dot x\cdot n(v)$. For $p(v)=1/\rho(v)$, $\dot v=L/\rho^2$ and $(d/dt)\|x\|=w_r$ give $p'(v)=-w_r/L$. Equation~\eqref{eq:unit-conic} for $y$ gives $p''+p=\kappa/L^2$. Hence, $p(v+s)=\kappa/L^2+(p(v)-\kappa/L^2)\cos s+p'(v)\sin s$, or
	\begin{equation}\label{eq:orb-binet}
		\frac1{\rho(v+s)}=\frac{\kappa(1-\cos s)}{L^2}+\frac{\cos s}{\rho(v)}-\frac{w_r}{L}\sin s .
	\end{equation}
	Let $a,e,u$ be those defined before Claim~\ref{cl:kepler-rates} for $y$. Claim~\ref{cl:kepler-rates} applied to $y$ gives
	\begin{subequations}\label{eq:kepler-parameter-rate}
		\begin{equation}
			\mathcal E_\kappa(x,\dot x)=-\kappa/(2a).
		\end{equation}
		Also, with $u$ as a function of $t$,
		\begin{equation}
			\frac{d}{dt}(u-e\sin u)=\operatorname{sgn}(L)\sqrt\kappa\,a^{-3/2}
			=\operatorname{sgn}(L)(-2\mathcal E_\kappa(x,\dot x))^{3/2}/\kappa.
		\end{equation}
	\end{subequations}
	Since $e<1$, the point $x$ in~\eqref{eq:kepler-state} is a positive multiple of $p$ exactly for $u\in2\pi\mathbb Z$, and $\arg x$ increases with $u$, since $x\times\partial_u x=a^2\sqrt{1-e^2}(1-e\cos u)>0$. Increasing $\arg x$ by $2\pi j$ thus increases $u-e\sin u$ by $2\pi j$ for every $j\in\mathbb Z$. Dividing~\eqref{eq:kepler-parameter-rate} by $\dot v=L/\rho(v)^2$ and integrating from any $v\in\mathbb R$ gives
	\begin{equation}\label{eq:whole-turn-phase}
		\frac{(-2\mathcal E_\kappa(x,\dot x))^{3/2}}{\kappa L}
		\int_v^{v+2\pi j}\rho(s)^2\,ds=2\pi j\,\operatorname{sgn}(L).
	\end{equation}

	For $\kappa>0$ and $L\ne0$, let $p:\mathbb R\to(0,\infty)$ be $C^2$ with $p''+p=\kappa/L^2$. On any interval take $v(t)$ satisfying $\dot v=Lp(v)^2$, and set $x(t)=n(v(t))/p(v(t))$.
	\begin{claim}\label{cl:binet-converse}$\ddot x=-\kappa g(x)$.\end{claim}
	\begin{claimproof}
		Since $n''=-n$ and $\dot v=Lp(v)^2$, differentiation gives $\dot x=L(-p'(v)n(v)+p(v)n'(v))$ and
		\begin{equation}
			\ddot x=-L^2p(v)^2(p''(v)+p(v))n(v)=-\kappa g(x).\qedhere
		\end{equation}
	\end{claimproof}
	For $y_1,y_2$ of~\eqref{eq:reference-paths}, differentiation of~\eqref{eq:reference-clocks} gives $r_i(\varphi_i)^2\dot\varphi_i=y_i\times\dot y_i=L_i^0$, with $L_1^0=h$ and $L_2^0=-(h^{-2}+d)^{-1/2}$. By their definitions, $1/r_1$ and $1/r_2$ satisfy $(1/r_i)''+1/r_i=(L_i^0)^{-2}$. Claim~\ref{cl:binet-converse} thus gives $\ddot y_i=-g(y_i)$. 
	For $i\in\{1,2\}$, let $e_i=\|e_{\rm vec}\|$ and $a_i=L^2/(1-e^2)$ be the quantities of~\eqref{eq:kepler-vector} and~\eqref{eq:ellipse-axes} at $(x,w)=(y_i(0),\dot y_i(0))$. By the definition of $r_1$,
	\begin{equation*}
		h^2/r_1(v)=1+\sqrt{1-h^2}\cos v.
	\end{equation*}
	Comparing the constant, $\cos v$ and $\sin v$ coefficients with~\eqref{eq:unit-conic} for $y_1$ gives
	\begin{equation*}
		(L_1^0,e_1,a_1)=(h,\sqrt{1-h^2},1).
	\end{equation*}
	By the definition of $r_2$ and $\cos(v-\pi/2)=\sin v$,
	\begin{equation*}
		1/r_2(v)=h^{-2}+d+h^{-2}\sqrt{1-h^2}\cos v-d\sin v.
	\end{equation*}
	Comparing with~\eqref{eq:unit-conic} for $y_2$ gives $(L_2^0)^{-2}=h^{-2}+d$ and $e_2^2(L_2^0)^{-4}=(1-h^2)h^{-4}+d^2$. By $a=L^2/(1-e^2)$ and the second equation in~\eqref{eq:return-launch}, $a_2$ equals
	\[
	\frac{h^{-2}+d}{(h^{-2}+d)^2-(1-h^2)h^{-4}-d^2}
	=\frac{1+dh^2}{1+2d}=(1+H^{-1})^{-2/3}.
	\]
	For $i\in\{1,2\}$ and $t\in\mathbb R$, \eqref{eq:unit-conic} with $L^2=a(1-e^2)$, $a_i\le1$ and $0\le e_i<1$ give
	\begin{subequations}\label{eq:reference-radius-speed}
		\begin{equation}
			\|y_i(t)\|\le a_i(1+e_i)<2.
		\end{equation}
		The two displays for $h^2/r_1(v)$ and $1/r_2(v)$ above give
		\begin{equation}
			\|y_i(t)\|^{-1}\le2h^{-2}+2d.
		\end{equation}
		Since $dh^2\le1$, Claim~\ref{cl:kepler-rates} gives
		\begin{equation}
			\|\dot y_i(t)\|^2=2/\|y_i(t)\|-a_i^{-1}\le4h^{-2}+4d\le 9h^{-2}.
		\end{equation}
	\end{subequations}
	By Claim~\ref{cl:kepler-rates} and~\eqref{eq:whole-turn-phase}, $M_i(v+2\pi j)=M_i(v)+2\pi j$ for $i=1,2$ and $j\in\mathbb Z$. By~\eqref{eq:reference-paths}, $\varphi_1(t+2\pi)=\varphi_1(t)+2\pi$, and for $j\ge1$, $\varphi_2(t+2\pi j)-\varphi_2(t)\in2\pi\mathbb Z$ exactly when $j(H+1)/H\in\mathbb Z$, or $H\mid j$. Hence,
	\begin{equation}\label{eq:reference-period-advance}
		(\varphi_1(t+2\pi H)-\varphi_1(t),\,\varphi_2(t+2\pi H)-\varphi_2(t))
		=2\pi(H,-H-1).
	\end{equation}
	Because $\dot\varphi_1-\dot\varphi_2>0$ and, by~\eqref{eq:reference-period-advance}, $\varphi_1-\varphi_2$ increases by $2\pi(2H+1)$ over $[t,t+2\pi H)$, this interval contains exactly $2H+1$ times $s$ with $\varphi_1(s)-\varphi_2(s)\in2\pi\mathbb Z$. Define
	\[
	\Psi(v)=\frac{(H+1)M_1(v)+H M_2(v)}{2H+1}.
	\]
	Differentiating~\eqref{eq:reference-clocks} gives $M_1'=r_1^2/h$ and $M_2'=(1+H^{-1})r_2^2\sqrt{h^{-2}+d}$. Consequently
	\begin{equation}\label{eq:kepler-grid-rate}
		\Psi'(v)=\frac{H+1}{2H+1}\left(\frac{r_1(v)^2}{h}+\sqrt{h^{-2}+d}\,r_2(v)^2\right).
	\end{equation}
	For every real $k\in[-H,H]$, let $v_k$ be the unique solution of $\Psi(v_k)=-2\pi(k+1/3)/(2H+1)$. Existence and uniqueness follow from $\Psi^{\prime}>0$ and $\Psi(v+2\pi)=\Psi(v)+2\pi$.
	By~\eqref{eq:kepler-grid-rate} and $\Psi(\pi/2)=0$, the equation defining $\vartheta_\sigma$ is $\Psi(\vartheta_\sigma)=-2\pi(\sigma\gamma+1/3)/(2H+1)$, so $v_{\sigma\gamma}=\vartheta_\sigma$ for $\sigma=\pm1$.
	Given $j\in\mathbb Z$, let $k$ be the unique integer in $[-H,H]$ with $2k\equiv j\bmod (2H+1)$ since $\gcd(2,2H+1)=1$. Set $\ell=(j-2k)/(2H+1)$ and $t=1+2\pi(H\ell+k)+M_1(v_k)$. Since $M_i(v+2\pi)=M_i(v)+2\pi$ for $i=1,2$,
	\begin{subequations}\label{eq:conjunction-two-clocks}
		\begin{equation}
			M_1(v_k+2\pi(H\ell+k))=t-1.
		\end{equation}
		Since $(H+1)M_1(v_k)+HM_2(v_k)=-2\pi(k+1/3)$,
		\begin{equation}
			M_2(v_k-2\pi((H+1)\ell+k))=-(1+H^{-1})(t-1)-2\pi/(3H).
		\end{equation}
	\end{subequations}
	Equations~\eqref{eq:reference-paths} and~\eqref{eq:conjunction-two-clocks} give $\varphi_1(t)-\varphi_2(t)=2\pi((2H+1)\ell+2k)=2\pi j$. Since $\varphi_1-\varphi_2$ is strictly increasing, $t$ is the unique time with $\varphi_1(t)-\varphi_2(t)=2\pi j$.
	
	Define $\mathcal N=\{v\in\mathbb R:\min_{j\in\mathbb Z}|v-\pi/2-2\pi j|<1/8\}$.
	Fix $v\in[\pi/2-1/8,\pi/2+1/8]$ and $i\in\{1,2\}$.
	\begin{claim}\label{cl:arc-radius}$\max\{h^2/(4r_i(v)),\,7r_i(v)/(8h^2),\,(r_i(v)+|r_i'(v)|+|r_i''(v)|)/(20h^2)\}\le1$.\end{claim}
	\begin{claimproof}
		By the definitions of $r_1,r_2$ and $\cos(v-\pi/2)=\sin v$,
		\[
		h^2/r_i(v)=1+\sqrt{1-h^2}\cos v+[i=2]\,dh^2(1-\sin v).
		\]
		Define $f=h^2/r_i$. Since $|v-\pi/2|\le1/8$ gives $|\cos v|\le1/8$, $7/8\le f\le4$ and $\max(|f'|,|f''|)\le1+dh^2\le2$. Differentiating $r_i=h^2/f$ gives
		\begin{equation}\label{eq:arc-radius-derivatives}
			\frac{r_i+|r_i'|+|r_i''|}{h^2}
			\le f^{-1}+(|f'|+|f''|)f^{-2}+2|f'|^2 f^{-3}
			\le 8/7+4(8/7)^2+8(8/7)^3<20 .\qedhere
		\end{equation}
	\end{claimproof}
	\begin{claim}\label{cl:arc-rate}$\max\{h^3/(16\Psi'(v)),\,(\Psi'(v)+|\Psi''(v)|)/(24h^3)\}\le1$.\end{claim}
	\begin{claimproof}
		By~\eqref{eq:kepler-grid-rate}, the bounds $h^2/4\le r_i\le(8/7)h^2$ of Claim~\ref{cl:arc-radius} and $h^{-1}\le\sqrt{h^{-2}+d}\le\sqrt2/h$ give
		\begin{subequations}\label{eq:arc-clock-curvature}
			\begin{equation}
				h^3/16\le\Psi'(v)\le(1+\sqrt2)(8/7)^2h^3.
			\end{equation}
			Differentiating~\eqref{eq:kepler-grid-rate} and using $|r_i'|=h^2|f'|/f^2\le2(8/7)^2h^2$ from the proof of Claim~\ref{cl:arc-radius} gives
			\begin{equation}
				|\Psi''(v)|\le\frac{2(H+1)}{2H+1}\left(h^{-1}|r_1r_1'|+\sqrt{h^{-2}+d}\,|r_2r_2'|\right)
				\le4(1+\sqrt2)(8/7)^3h^3.
			\end{equation}
			Adding the upper bounds,
			\begin{equation}
				\frac{\Psi'(v)+|\Psi''(v)|}{h^3}\le(1+\sqrt2)(8/7)^2(1+32/7)<24.\qedhere
			\end{equation}
		\end{subequations}
	\end{claimproof}
	Since $r_1(\pi/2)=r_2(\pi/2)=h^2$ and $0<d\le1/H$,~\eqref{eq:kepler-grid-rate} gives
	\begin{equation}\label{eq:grid-angle-slope}
		\Psi'(\pi/2)=\frac{(H+1)h^4}{2H+1}(h^{-1}+\sqrt{h^{-2}+d})=h^3(1+O(P/H)).
	\end{equation}
	Fix a real $k\in[-H,H]$.
	\begin{claim}\label{cl:grid-longitude}$v_k-\pi/2=-2\pi(k+1/3)/((2H+1)h^3)+O(P(1+|k|)^2/H^2)\quad(|k|\le H^{9/10})$.\end{claim}
	\begin{claimproof}
		For $|k|\le H^{9/10}$ and $s_b\ge120$, the bound $h^{-1}\le H^{2/s_b}$ gives
		\[
		|\Psi(v_k)|/h^3\le2\pi H^{-1/10+6/s_b}\le2\pi H^{-1/20}.
		\]
		By Claim~\ref{cl:arc-rate} and $\Psi(\pi/2)=0$,
		\begin{equation}\label{eq:clock-ray-bracket}
			|\Psi(v_k)|=\frac{2\pi|k+1/3|}{2H+1}<\frac{h^3}{128}\le\min_{\sigma\in\{-1,1\}}|\Psi(\pi/2+\sigma/8)|.
		\end{equation}
		By~\eqref{eq:clock-ray-bracket} and $\Psi'>0$, $|v_k-\pi/2|<1/8$, so Claim~\ref{cl:arc-rate} gives
		\begin{subequations}\label{eq:grid-clock-remainder}
			\begin{equation}
				|v_k-\pi/2|\le16h^{-3}\left|\int_{\pi/2}^{v_k}\Psi'(u)\,du\right|
				\le16\pi(1+|k|)/(Hh^3).
			\end{equation}
			Taylor's theorem for $\Psi$ at $\pi/2$ with $\Psi(\pi/2)=0$, divided by $\Psi'(\pi/2)$, and Claim~\ref{cl:arc-rate} give
			\begin{equation}
				\left|v_k-\pi/2-\frac{\Psi(v_k)}{\Psi'(\pi/2)}\right|
				\le\frac{24h^3}{2(h^3/16)}|v_k-\pi/2|^2\le\frac{P(1+|k|)^2}{H^2}.
			\end{equation}
		\end{subequations}
		By~\eqref{eq:grid-angle-slope}, $|1/\Psi'(\pi/2)-h^{-3}|\le P/(Hh^3)$. Using $\Psi(v_k)=-2\pi(k+1/3)/(2H+1)$ in~\eqref{eq:grid-clock-remainder} gives
		\[
		\left|v_k-\frac{\pi}{2}+\frac{2\pi(k+1/3)}{(2H+1)h^3}\right|
		\le\frac{P(1+|k|)^2}{H^2}+\frac{2\pi|k+1/3|P}{(2H+1)Hh^3}
		\le\frac{P(1+|k|)^2}{H^2}.\qedhere
		\]
	\end{claimproof}
	
	Multiplying the definition of $r_2$ by $r_1(v)r_2(v)$ gives
	\begin{equation}\label{eq:radial-difference}
		\begin{aligned}
			(r_1-r_2)(v)&=d r_1(v)r_2(v)(1-\cos(v-\pi/2)).
		\end{aligned}
	\end{equation}
	\begin{claim}\label{cl:reference-gap-expansion}$(r_1-r_2)(v_k)/W=(3k+1)^2+O(P(1+|k|)^3/H)\quad(|k|\le H^{1/8})$.\end{claim}
	\begin{claimproof}
		Define $x=v_k-\pi/2$ and $s=-2\pi(k+1/3)/((2H+1)h^3)$. For $|k|\le H^{1/8}$, Claim~\ref{cl:grid-longitude} gives $|x-s|\le P(1+|k|)^2/H^2$ and $|x|+|s|\le P(1+|k|)/H$. By Claim~\ref{cl:arc-radius}, $|(r_1r_2)'|/h^4\le 2(8/7)20<48$. Since $r_1(\pi/2)r_2(\pi/2)=h^4$,~\eqref{eq:radial-difference} and Taylor's inequality give
		\begin{equation}\label{eq:reference-gap-taylor}
			\left|\frac{(r_1-r_2)(v_k)}{dh^4}-\frac{s^2}{2}\right|
			\le 48|x|\,\frac{x^2}{2}+\frac{x^4}{24}+\frac{|x-s|(|x|+|s|)}{2}
			\le \frac{P(1+|k|)^3}{H^3}.
		\end{equation}
		By~\eqref{eq:return-launch}, $dh^4/W\le PH^2$ and $dh^4s^2/(2W)=9(k+1/3)^2=(3k+1)^2$. Multiply~\eqref{eq:reference-gap-taylor} by $dh^4/W$.
	\end{claimproof}
	Fix $k\in[-H,H]\cap\mathbb Z$ with $v_k\in\mathcal N$.
	\begin{claim}\label{cl:near-lift}$\big(v_k-\pi/2,\ Hh^3|v_k-\pi/2|/(1+|k|)\big)\in(-1/8,1/8)\times[1/36,64]$.\end{claim}
	\begin{claimproof}
		Let $v_k=\pi/2+2\pi j+s$ with $j\in\mathbb Z$ and $|s|<1/8$. By $\Psi(v+2\pi)=\Psi(v)+2\pi$, $\Psi(\pi/2)=0$ and Claim~\ref{cl:arc-rate},
		\[
		2\pi|j|\le|\Psi(v_k)|+|\Psi(\pi/2+s)|\le2\pi|k+1/3|/(2H+1)+24h^3/8<2\pi .
		\]
		Hence, $j=0$. By Claim~\ref{cl:arc-rate},
		\begin{equation}\label{eq:supp-ray-offset}
			\frac{h^3|s|}{16}\le\left|\int_{\pi/2}^{\pi/2+s}\Psi'(v)\,dv\right|
			=\frac{2\pi|k+1/3|}{2H+1}\le24h^3|s|.
		\end{equation}
		Since $(1+|k|)/3\le|k+1/3|\le1+|k|$ and $2H\le2H+1\le3H$, equation~\eqref{eq:supp-ray-offset} gives
		\[
		1/36<\pi/108\le Hh^3|s|/(1+|k|)\le16\pi<64.\qedhere
		\]
	\end{claimproof}
	Fix an integer $k$ with $|k|\le H$.
	\begin{claim}\label{cl:orb-grid}$(r_1-r_2)(v_k)\ge [v_k\in\mathcal N]\,2^{-18}Wk^2+[v_k\notin\mathcal N]\,dh^4/2000$.\end{claim}
	\begin{claimproof}
		Set $s=\min_{j\in\mathbb Z}|v_k-\pi/2-2\pi j|$. We use~\eqref{eq:radial-difference} and 
		\[
		1-\cos s=2\sin^2(s/2)\ge2s^2/\pi^2
		\]
		for $0\le s\le\pi$. If $s<1/8$, then $v_k\in\mathcal N$, and $r_1r_2\ge h^4/16$ from Claim~\ref{cl:arc-radius}, Claim~\ref{cl:near-lift} and $W\le d/(H^2h^2)$ give
		\begin{equation*}
			s<1/8\implies (r_1-r_2)(v_k)\ge dh^4s^2/128\ge\frac{d(1+|k|)^2}{128\cdot36^2H^2h^2}\ge2^{-18}Wk^2.
		\end{equation*}
		If $s\ge1/8$, then $v_k\notin\mathcal N$, and $r_i>h^2/3$ (shown below) gives
		\begin{equation}
			s\ge1/8\implies (r_1-r_2)(v_k)\ge d(h^2/3)^2(1-\cos(1/8))>dh^4/2000 .
		\end{equation}
		The third equation in~\eqref{eq:return-launch} and $2\pi/(2H+1)\le4/H$ give $W\le d/(H^2h^2)$. For every $v$,
		\[
		h^2/r_i(v)\le1+\sqrt{1-h^2}+2dh^2<3\implies r_i(v)>h^2/3.\qedhere
		\]
	\end{claimproof}
	
	Since $\gamma<2^b\le H^{9/10}$, the proof of Claim~\ref{cl:grid-longitude} gives $|v_{\pm\gamma}-\pi/2|<1/8$, and $v_{\pm\gamma}=\vartheta_\pm$. Integrating the bounds $h^3/16\le\Psi'\le24h^3$ of Claim~\ref{cl:arc-rate} from $\vartheta_+$ to $\vartheta_-$ gives
	\begin{equation}\label{eq:ray-width}
		|\vartheta_+-\vartheta_-|\asymp h^{-3}|\Psi(v_\gamma)-\Psi(v_{-\gamma})| =4\pi\gamma h^{-3}/(2H+1).
	\end{equation}
	Since $\vartheta_+<\pi/2<\vartheta_-$, $\max_\sigma|\vartheta_\sigma-\pi/2|\le|\vartheta_+-\vartheta_-|\le P/H$.
	Let $r(v)$ be $\|x\|$ as a function of $v=\arg x$ for the modified orbit $x$ of Appendix~\ref{app:launch}. Thus $r(\pi/2)=R(\pi/2)$ and $r'(\pi/2)=R'(\pi/2)$, and, by~\eqref{eq:kepler-parameter-rate} with $\kappa=1$ and $\mathcal E_1=-(1+H^{-1})^{2/3}/2$, $a=(1+H^{-1})^{-2/3}$ for $x$.
	\begin{claim}\label{cl:radial-perturbation}$\max\{H^3|(R-r_2)(\pi/2)|,\,H^2|(R-r_2)'(\pi/2)|\}\le P$.\end{claim}
	\begin{claimproof}
		Evaluate $R,R'$ at $\pi/2$. By~\eqref{eq:modified-profile}, $R-r_2$ is affine in $v$; its slope and~\eqref{eq:ray-width} give
		\begin{equation*}
			|(R-r_2)'|=\frac{W\xi(2-2^{-7n})}{|\vartheta_+-\vartheta_-|}\le PH^{-2}.
		\end{equation*}
		Since $r_2(\pi/2)=h^2$, the first inequality in~\eqref{eq:launch-radius-positive} gives
		\begin{equation*}
			|R-r_2|=|R(\pi/2)-h^2|\le PH^{-3}.\qedhere
		\end{equation*}
	\end{claimproof}
	For $(u,v)\in\mathbb R^2$ on the segment from $(r_2(\pi/2),r_2'(\pi/2))$ to $(R(\pi/2),R'(\pi/2))$ define
	\begin{equation}\label{eq:retrograde-ray-velocity}
		\boldsymbol w(u,v)=\frac{(u,-v)}{\sqrt{u^2+v^2}}\,\sqrt{2/u-(1+H^{-1})^{2/3}} .
	\end{equation} The modified orbit has velocity $\boldsymbol w(R(\pi/2),R'(\pi/2))$ at $\arg x=\pi/2$ by its definition, and $y_2$ has velocity $\boldsymbol w(r_2(\pi/2),r_2'(\pi/2))$ at $\arg y_2=\pi/2$: there $\dot y_2=\dot\varphi_2\,(r_2'\,n(\pi/2)+r_2\,n'(\pi/2))$ with $\dot\varphi_2<0$, and $\|\dot y_2\|^2=2/r_2-(1+H^{-1})^{2/3}$ by Claim~\ref{cl:kepler-rates} and $a_2=(1+H^{-1})^{-2/3}$. By Claims~\ref{cl:arc-radius} and~\ref{cl:radial-perturbation}, $u\asymp h^2$, $|v|\le Ch^2$ and $\sqrt{2/u-(1+H^{-1})^{2/3}}\asymp h^{-1}$.
	Up to~\eqref{eq:launch-radius-coefficients}, $R,r_2,R',r_2'$ without argument denote the values at $\pi/2$.
	\begin{claim}\label{cl:launch-velocity}$\|\boldsymbol w(R,R')-\boldsymbol w(r_2,r_2')\|\le PH^{-2}$.\end{claim}
	\begin{claimproof}
		Differentiate~\eqref{eq:retrograde-ray-velocity} using $D(z/\|z\|)=(\operatorname{diag}(1,1)-zz^\top/\|z\|^2)/\|z\|$.
		\begin{equation}\label{eq:launch-velocity-derivative}
			\|D\boldsymbol w(u,v)\|\le\frac{\sqrt{2/u-(1+H^{-1})^{2/3}}}{\sqrt{u^2+v^2}}
			+\frac{1}{u^2\sqrt{2/u-(1+H^{-1})^{2/3}}}\le Ch^{-3}.
		\end{equation}
		Integrating~\eqref{eq:launch-velocity-derivative} along the segment and Claim~\ref{cl:radial-perturbation} give $\|\boldsymbol w(R,R')-\boldsymbol w(r_2,r_2')\|\le Ch^{-3}\|(R-r_2,R'-r_2')\|\le PH^{-2}$.
	\end{claimproof}
	\begin{claim}\label{cl:orb-init}$\max_{\sigma=\pm1}|(r-R)(\vartheta_\sigma)|\le PH^{-4}$.\end{claim}
	\begin{claimproof}
		Let $(w_1,w_2)=\boldsymbol w(u,v)$ and let $x$ solve $\ddot x=-g(x)$ from the state $((0,u),\boldsymbol w(u,v))$. At this state $x\times\dot x=-uw_1$ and $\dot x\cdot n(\pi/2)=w_2$. By~\eqref{eq:orb-binet} with $\kappa=1$, $L=-uw_1$ and $w_r=w_2$, the value of $1/\|x\|$ at $\arg x=\pi/2+s$ equals
		\[
		\frac{1-\cos s}{u^2 w_1^2}+\frac{\cos s}{u}+\frac{w_2\sin s}{uw_1}.
		\]
		Let $\Delta$ denote the difference between the values at $(u,v)=(R,R')$ and at $(u,v)=(r_2,r_2')$. Claims~\ref{cl:radial-perturbation} and~\ref{cl:launch-velocity} give $\|(\Delta u,\Delta w_1,\Delta w_2)\|\le PH^{-2}$. On the segment between these two points, $u\asymp h^2$, $w_1\asymp h^{-1}$ and $|w_2|\le P$ by~\eqref{eq:retrograde-ray-velocity}. For $C=(u^{-2}w_1^{-2},u^{-1},w_2/(uw_1))$ the Jacobian with respect to $(u,w_1,w_2)$ is
		\begin{equation}\label{eq:launch-radius-coefficients}
			DC=\begin{pmatrix}
				-2u^{-3}w_1^{-2}&-2u^{-2}w_1^{-3}&0\\
				-u^{-2}&0&0\\
				-w_2/(u^2w_1)&-w_2/(uw_1^2)&1/(uw_1)
			\end{pmatrix},\quad \|\Delta C\|\le\sup\|DC\|\,PH^{-2}\le PH^{-2}.
		\end{equation}
		Since $1/r(\pi/2+s)-1/r_2(\pi/2+s)=\Delta C\cdot(1-\cos s,\cos s,\sin s)$, \eqref{eq:launch-radius-coefficients} gives, on $|v-\pi/2|\le1/8$,
		\begin{equation*}
			\max_{j=0,1,2}\|\partial_v^j(1/r-1/r_2)\|_\infty\le PH^{-2}.
		\end{equation*}
		For the second derivative use
		\begin{equation*}
			(1/f)''=2(f')^2/f^3-f''/f^2\quad(f=1/r,\ 1/r_2).
		\end{equation*}
		Since $R-r_2$ is affine by~\eqref{eq:modified-profile}, $(R-r_2)''=0$. With the bounds of Claim~\ref{cl:arc-radius} for $r_2$,
		\begin{equation*}
			\|(r-R)''\|_\infty=\|(r-r_2)''\|_\infty\le PH^{-2}.
		\end{equation*}
		At $\pi/2$, $(r-R)=(r-R)'=0$ by the definition of $r$. By~\eqref{eq:ray-width},
		\begin{equation*}
			\begin{aligned}
				|(r-R)(\vartheta_\sigma)|&=\left|\int_{\pi/2}^{\vartheta_\sigma}(\vartheta_\sigma-v)(r-R)''(v)\,dv\right|
				\le PH^{-2}|\vartheta_\sigma-\pi/2|^2\le PH^{-4}.\quad\text{\qedhere}
			\end{aligned}
		\end{equation*}
	\end{claimproof}
	For $u,u'\in\mathbb R$ and $e,e'\in[0,1)$, set $\mathcal M=u-e\sin u$ and $\mathcal M'=u'-e'\sin u'$.
	\begin{claim}\label{cl:inverse-anomaly}$(1-e)|u-u'|\le|\mathcal M-\mathcal M'|+|e-e'|$.\end{claim}
	\begin{claimproof}
		Since $|\sin u-\sin u'|\le |u-u'|$ and $|\sin u'|\le1$,
		\begin{equation}
			|u-u'|=\left|\mathcal M-\mathcal M'+e(\sin u-\sin u')+(e-e')\sin u'\right|
			\le|\mathcal M-\mathcal M'|+e|u-u'|+|e-e'| .
		\end{equation}
		Subtract $e|u-u'|$.
	\end{claimproof}
	For $0\le e<1$, $u\in\mathbb R$ and the point $x$ of~\eqref{eq:kepler-state}, let $f$ be the continuous function of $u$ with $x=\|x\|(p,p^\perp)n(f)$ and $f=0$ at $u=0$. Identify $\mathbb R^2$ with $\mathbb C$ by $(1,0)\mapsto1$, $(0,1)\mapsto\mathrm i$. For $z=\sqrt{1-e}\cos(u/2)+\mathrm i\sqrt{1+e}\sin(u/2)$, \eqref{eq:kepler-state} and $\|x\|=a(1-e\cos u)$ give
	\[
	z^2=\cos u-e+\mathrm i\sqrt{1-e^2}\sin u=(1-e\cos u)\exp(\mathrm i f).
	\]
	Thus, $z\exp(-\mathrm i f/2)/\sqrt{1-e\cos u}$ is continuous in $u$, takes values in $\{-1,1\}$ and equals $1$ at $u=0$, hence equals $1$ for all $u$. Equivalently,
	\begin{subequations}\label{eq:kepler-lift}
		\begin{equation}
			n(f/2)=\frac{(\sqrt{1-e}\cos(u/2),\sqrt{1+e}\sin(u/2))}{\sqrt{1-e\cos u}}.
		\end{equation}
		Taking the dot product with $n(u/2)$ gives
		\begin{equation}
			n(u/2)\cdot n(f/2)=\frac{\sqrt{1-e}\cos^2(u/2)+\sqrt{1+e}\sin^2(u/2)}
			{\sqrt{1-e\cos u}}>0.
		\end{equation}
		Since $f-u=0$ at $u=0$, continuity and $\cos((f-u)/2)=n(u/2)\cdot n(f/2)>0$ give $|f-u|<\pi$. Thus,
		\begin{equation}
			f=u+4\arctan\!\left(\frac{n(u/2)\times n(f/2)}{1+n(u/2)\cdot n(f/2)}\right).
		\end{equation}
	\end{subequations}
	For $0<x<1$ and integers $m\ge1$,
	\begin{subequations}\label{eq:kepler-eval}
		\begin{equation}
			\pi=16\arctan(1/5)-4\arctan(1/239).
		\end{equation}
		Also,
		\begin{equation}
			\left|\arctan x-\sum_{j=0}^{m-1}(-1)^j x^{2j+1}/(2j+1)\right|\le x^{2m+1}/(2m+1).
		\end{equation}
	\end{subequations}
	The identity $\tan(2t)=2\tan t/(1-\tan^2t)$~\href{https://dlmf.nist.gov/4.21}{(NIST DLMF, \S4.21)} gives $\tan(2\arctan(1/5))=5/12$ and then $\tan(4\arctan(1/5))=120/119$.
	Thus,
	\[
	\tan(4\arctan(1/5)-\arctan(1/239))=(120\cdot239-119)/(119\cdot239+120)=1.
	\]
	The angle $4\arctan(1/5)-\arctan(1/239)$ lies in $(0,4/5)\subset(0,\pi/2)$, so it equals $\pi/4$. Integrating $(1+t^2)^{-1}-\sum_{j=0}^{m-1}(-t^2)^j=(-t^2)^m/(1+t^2)$ over $[0,x]$ gives the second line of~\eqref{eq:kepler-eval}:
	
	\[
	\left|\int_0^x\left((1+t^2)^{-1}-\sum_{j=0}^{m-1}(-t^2)^j\right)dt\right|
	=\left|\int_0^x\frac{(-t^2)^m}{1+t^2}\,dt\right|\le x^{2m+1}/(2m+1).
	\]
	Fix $C>0$, $|x|\le C$ and an integer $q\ge1$. Take $m=\lceil C+1\rceil(q+3)$. For $w=x/(1+\sqrt{1+x^2})$, $|w|\le C/(1+C)$ and $(1+1/C)^{\lceil C\rceil}\ge1+\lceil C\rceil/C\ge2$. Since $\arctan x=2\arctan w$,~\eqref{eq:kepler-eval} gives
	\begin{subequations}\label{eq:elementary-series-cost}
		\begin{equation}
			\left|\arctan x-2\sum_{j=0}^{m-1}\frac{(-1)^jw^{2j+1}}{2j+1}\right|
			\le 2|w|^{2m+1}\le 2\bigl(2^{-1/\lceil C\rceil}\bigr)^{\lceil C\rceil(q+1)}=2^{-q}.
		\end{equation}
		For $\chi\in\{\sin,\cos\}$, \href{https://dlmf.nist.gov/1.4.vi}{Taylor's formula} and the series for $e^{2C}$ give
		\begin{equation}
			\left|\chi(x)-\sum_{j=0}^m\frac{\chi^{(j)}(0)x^j}{j!}\right|
			\le\frac{C^{m+1}}{(m+1)!}\le2^{-(m+1)}e^{2C}\le2^{3C-m-1}\le2^{-q}.
		\end{equation}
	\end{subequations}
	For a nonnegative rational $a$ and an integer $q\ge1$, apply \hyperlink{supp-integer-bisection}{integer bisection} on $\{0,\ldots,\lceil 2^q\max(1,a)\rceil\}$ with $B(k)=[(k+1)^2>2^{2q}a]$. The returned integer is $\lfloor2^q\sqrt a\rfloor$, giving error $<2^{-q}$ after division by $2^q$. To enclose $\sqrt t$ for a number $t\ge0$ known to lie in an interval $[l,r]$, replace $l$ by $\max(l,0)$ and compute $\sqrt l$ and $\sqrt r$ in this way. The proof of Lemma~\ref{lm:rounded-launch} uses four facts. With $(x)_1=x\cdot p$ and $(x)_2=x\cdot p^\perp$ as in~\eqref{eq:ellipse-axes},
	\begin{equation*}
		\cos u=(x)_1/a+e.
	\end{equation*}
	Also,
	\begin{equation*}
		\sin u=(x)_2/(a\sqrt{1-e^2}).
	\end{equation*}
	The map $u\mapsto u-e\sin u$ has derivative $1-e\cos u$, and for $y_1$ and the modified orbit ($1-e\ge h^2/8$ is shown in the proof of Lemma~\ref{lm:rounded-launch})
	\begin{equation*}
		|(u-e\sin u)'|\ge1-e\ge1/P.
	\end{equation*}
	By Claim~\ref{cl:arc-rate}, for $|v-\pi/2|\le1/8$,
	\begin{equation*}
		\Psi'(v)\ge h^3/16.
	\end{equation*}
	Apply $d\ge0$ operations from $\{+,-,\times,\,t\mapsto1/t,\,\sqrt{\cdot},\,\sin,\,\cos,\,\arctan\}$ in sequence to real inputs and earlier outputs. In a perturbed run each input, and each output after its operation, is changed by at most $\eta\ge0$, and every operation is defined. Let $K\ge2$ bound the absolute values of all inputs and outputs of the exact run, with $|t|\ge K^{-1}$ wherever $1/t$ is taken and $\sqrt t\ge K^{-1}$ wherever $\sqrt t$ is taken. Let $E_j$ be the largest absolute difference between exact and perturbed values among the inputs and first $j$ outputs ($0\le j\le d$).
	\begin{claim}\label{cl:finite-expression}$ (4K^2)^{d+1}\eta\le1\ \Longrightarrow\ E_d\le(4K^2)^d\eta$.\end{claim}
	\begin{claimproof}
		At step $j<d$ define $E=E_j\le(4K^2)^j\eta\le1/(4K^2)$. Let $a,b$ be operands of the exact run and $\widetilde a,\widetilde b$ their perturbed values, with $|\widetilde a-a|,|\widetilde b-b|\le E$. Then $|(\widetilde a\pm\widetilde b)-(a\pm b)|\le2E$. Before the change by $\eta$ of the output, the other algebraic operations satisfy
		\begin{subequations}\label{eq:operation-errors}
			\begin{equation}
				|\widetilde a\widetilde b-ab|\le (2K+E)E.
			\end{equation}
			For $|b|\ge1/K$, $|\widetilde b|\ge|b|/2$ gives
			\begin{equation}
				|1/\widetilde b-1/b|=|\widetilde b-b|/|b\widetilde b|\le2K^2 E.
			\end{equation}
			For $\sqrt b\ge1/K$,
			\begin{equation}
				|\sqrt{\widetilde b}-\sqrt b|=|\widetilde b-b|/(\sqrt{\widetilde b}+\sqrt b)\le K E.
			\end{equation}
		\end{subequations}
		Sine, cosine and arctangent have derivative bounded by one in absolute value. By~\eqref{eq:operation-errors},
		\begin{equation}\label{eq:expression-induction}
			E_0\le\eta,\quad E_{j+1}\le2K^2 E_j+\eta\le(4K^2)^{j+1}\eta .\qedhere
		\end{equation}
	\end{claimproof}
	For a unit vector $z$, compute a value of $\arg z$ as follows.
	\begin{enumerate}
		\item Compute $\widehat z\in\mathbb Q^2$ with $\|\widehat z-z\|_\infty\le1/32$.
		\item Set $j\leftarrow\min\operatorname*{arg\,max}_{l\in\{-1,0,1,2\}}n(l\pi/2)\cdot\widehat z$.
	\end{enumerate}
	Since $n(j\pi/2)\cdot\widehat z=\|\widehat z\|_\infty$ and $\|\widehat z-z\|_\infty\le1/32$, $n(j\pi/2)\cdot z\ge\|z\|_\infty-2/32>1/2$. The identity $\tan(\phi/2)=\sin\phi/(1+\cos\phi)$ for $\phi=\arg z-j\pi/2$ gives
	\begin{equation}\label{eq:lift-chart}
		\arg z\equiv \frac{j\pi}{2}+2\arctan\!\left(\frac{n(j\pi/2)\times z}{1+n(j\pi/2)\cdot z}\right)\pmod{2\pi}.
	\end{equation}
	Since $|n(j\pi/2)\times z|\le1$ and $1+n(j\pi/2)\cdot z>3/2$, the fraction in~\eqref{eq:lift-chart} has modulus $<2/3$. The right side of~\eqref{eq:lift-chart} has absolute value $\le\pi+2\arctan(2/3)<2\pi$.
	
	Let $f:[l,r]\to\R$ have a zero $x_0$ and derivative $f'\ge c>0$, with $l<r$, and let $q\ge1$ be integral. The following procedure returns a number $\widehat x$.
	\begin{enumerate}
		\item $(a,b)\leftarrow(l,r)$.
		\item If $b-a\le2^{-q}$, return $(a+b)/2$.
		\item Set $x\leftarrow(a+b)/2$. Compute $y$ with $|y-f(x)|\le c2^{-q-1}$. If $|y|\le c2^{-q-1}$, return $x$.
		\item If $y>0$, set $b\leftarrow x$; otherwise set $a\leftarrow x$. Repeat from step 2.
	\end{enumerate}
	\begin{claim}\label{cl:bisect-root}$|\widehat x-x_0|\le2^{-q}$.\end{claim}
	\begin{claimproof}
		For each $x$ in step 3, $c|x-x_0|\le|f(x)-f(x_0)|=|f(x)|$. If step 3 returns $x$, then
		\begin{subequations}\label{eq:bisect-sign}
			\begin{equation}
				|y|\le c2^{-q-1}\implies c|x-x_0|\le|y|+c2^{-q-1}\le c2^{-q}.
			\end{equation}
			Otherwise step 4 keeps the half of $[a,b]$ that contains $x_0$, since
			\begin{equation}
				|y|>c2^{-q-1}\implies \operatorname{sgn}(y)=\operatorname{sgn}(f(x))=\operatorname{sgn}(x-x_0).
			\end{equation}
		\end{subequations}
		After $j=\max(0,\lceil q+\log_2(r-l)\rceil)$ executions of step 4 the interval $[a,b]$ still contains $x_0$ by~\eqref{eq:bisect-sign} and has width $2^{-j}(r-l)\le2^{-q}$, so step 2 returns a point within $2^{-q-1}$ of $x_0$.
	\end{claimproof}
	For an integer $j$, compute $\pi$ to error $2^{-q}/(2+2|j|)$ by~\eqref{eq:kepler-eval}. Multiplication by $2j$ gives error at most $2^{-q}$ using $q+1+\lceil\log_2(1+|j|)\rceil$ fractional bits.
	
	For $\sigma=\pm1$, by the proof of Claim~\ref{cl:grid-longitude} with $k=\sigma\gamma$, $s=\vartheta_\sigma-\pi/2$ is the unique solution of
	\[
	\Psi(\pi/2+s)+2\pi(\sigma\gamma+1/3)/(2H+1)=0,\quad |s|\le1/8 .
	\]
	The first equation in~\eqref{eq:return-launch}, $\sqrt{2-h^2}\le\sqrt2$ and $\gamma<\alpha$ give
	\begin{equation*}
		\xi^2\le9\sqrt2\,\alpha\gamma h^2<16\alpha^2h^2.
	\end{equation*}
	Since $h>\xi/(4\alpha)$, Claim~\ref{cl:arc-rate} gives
	\begin{equation*}
		\Psi'(\pi/2+s)\ge h^3/16>(\xi/(4\alpha))^3/16.
	\end{equation*}
	Let $x$ be $y_1$ or $y_2$ at a time with $v=\arg x$ and $|v-\pi/2|\le1/8$, or the modified orbit at $\arg x=v=\pi/2$, and let $\rho$ be $r_1$, $r_2$ or $r$, respectively. At that state let $L=x\times\dot x$ and $e=\|e_{\rm vec}\|$, and let $f,u\in[0,2\pi)$ be the angles of~\eqref{eq:kepler-lift} reduced modulo $2\pi$.
	\begin{claim}\label{cl:ray-branch}$(f,u,\min\{\sin f,1+\cos u\})\in(0,\pi)^2\times[1/32,\infty)$.\end{claim}
	\begin{claimproof}
		For $\rho=r_i$, $L^2/h^2\ge1/(1+dh^2)\ge1/2$. Since $|v-\pi/2|\le1/8$, $h\le1/64$ and $d\le1/H$,
		\[
		\frac{h^2r_i'(v)}{r_i(v)^2}=\sqrt{1-h^2}\sin v+[i=2]dh^2\cos v\ge \sqrt{1-2^{-12}}\cos(1/8)-dh^2\ge1/2.
		\]
		In this proof, $R,R',r_2,r_2'$ without argument denote the values at $\pi/2$. Thus $r_2=h^2$ and $r_2'=h^2\sqrt{1-h^2}$. Claim~\ref{cl:radial-perturbation} gives $R/h^2=1+O(PH^{-3}/h^2)$ and $R'/h^2=\sqrt{1-h^2}+O(PH^{-2}/h^2)$. For $\rho=r$, \eqref{eq:retrograde-ray-velocity} and Claim~\ref{cl:launch-velocity} give
		\[
		\big||L|-(h^{-2}+d)^{-1/2}\big|
		\le |R-r_2|\|\boldsymbol w(R,R')\|+h^2\|\boldsymbol w(R,R')-\boldsymbol w(r_2,r_2')\|
		\le PH^{-2}.
		\]
		Since $h^{-1}\le\xi^{-2}$ and $H=\xi^{-s_b}$, all three ratios $R/h^2,R'/h^2,|L|/h$ tend to one as $n\to\infty$. Thus, 
		\[
		L^2R'/R^2\ge1/4
		\]
		for all sufficiently large $n$, and for $\rho\in\{r_1,r_2,r\}$,
		\[
		e\sin f=-\partial_v(1+e\cos f)=-\partial_v(L^2/\rho)=L^2\rho'/\rho^2\ge1/4.
		\] Comparing the second coordinates in~\eqref{eq:kepler-state} and in $x=\rho(p,p^\perp)n(f)$, with $\rho=a(1-e^2)/(1+e\cos f)$ from~\eqref{eq:unit-conic}, then gives
		\begin{equation*}
			\sin u=\sqrt{1-e^2}\sin f/(1+e\cos f)>0.
		\end{equation*}
		Using $1+\cos f\ge\sin^2 f/2$ gives
		\begin{equation*}
			1+\cos u=(1+e)(1+\cos f)/(1+e\cos f)\ge\sin^2 f/2\ge1/32 .\qedhere
		\end{equation*}
	\end{claimproof}
	For each $v$ with $|v-\pi/2|\le1/8$ and $x$ as before Claim~\ref{cl:ray-branch}, \eqref{eq:unit-conic} in the form $L^2/\rho=1+e\cos f$ and its derivative in $v$ give
	\[
	(\cos f,\sin f)=\big(L^2/\rho-1,\,L^2\rho'/\rho^2\big)/e .
	\]
	Since $u\in(0,\pi)$ by Claim~\ref{cl:ray-branch}, $u(v)=2\arctan(\sin u/(1+\cos u))$. By Claim~\ref{cl:kepler-rates} and $\dot v=L/\rho^2$, the functions of~\eqref{eq:reference-clocks} are
	\[
	M_i(v)=u(v)-e_i\sin u(v)-u(\pi/2)+e_i\sin u(\pi/2).
	\]
	The values $M_1(v),M_2(v)$ give $\Psi(v)=((H+1)M_1(v)+HM_2(v))/(2H+1)$. By~\eqref{eq:ray-width},
	\[
	|\vartheta_+-\vartheta_-|^{-1}\le PH .
	\]
	Thus, the division by $\vartheta_+-\vartheta_-$ in~\eqref{eq:modified-profile}, used for $R(\pi/2)$ and $R'(\pi/2)$, needs $O(\log H)$ additional bits of precision.
	
	Let $i\in\{1,2\}$ and $t_r=1-[i=2]\,2\pi/(3(H+1))$. Let $x=y_1$ if $i=1$ and let $x$ be the modified orbit if $i=2$; then $\arg x(t_r)=\pi/2$. Let $u$ be the continuous angle defined before Claim~\ref{cl:kepler-rates} for $x$, chosen so that its value $u_r$ at time $t_r$ lies in $(0,\pi)$ (Claim~\ref{cl:ray-branch}), and let $u_0$ be its value at time $0$. Claim~\ref{cl:kepler-rates} gives
	\begin{subequations}\label{eq:ray-launch-clock}
		\begin{equation}
			u_0-e\sin u_0=u_r-e\sin u_r-t_r\operatorname{sgn}(L)a^{-3/2}.
		\end{equation}
		With $f(u)$ from~\eqref{eq:kepler-lift},
		\begin{equation}
			\arg x(0)=\pi/2+f(u_0)-f(u_r).
		\end{equation}
	\end{subequations}
	\begin{technicallemma}\label{lm:rounded-launch}
		Given $I_{\rm grid}$ and $(\alpha,\beta,\gamma)=T_{\rm grid}(I_{\rm grid})$, one can compute in polynomial bit time $\widetilde m_2$ and $(\widetilde x_i(0),\dot{\widetilde x}_i(0))_{i=1,2}$ with coordinates in $H^{-6}\mathbb Z$ and the error bound~\eqref{eq:round-launch-coordinate}.
	\end{technicallemma}
	\begin{proof}
		Compute $h$ by the bisection following~\eqref{eq:launch-height-test}, $\theta$ by Claim~\ref{cl:bisect-root} applied to $t\mapsto6(t-1)(t+1)^3-t^2$ on $[1,11/10]$ with $c=1$, $\omega$ by its definition, and $d,W,\mu$ by~\eqref{eq:return-launch}. Compute $\vartheta_\pm$ by Claim~\ref{cl:bisect-root} applied to $v\mapsto\Psi(v)+2\pi(\pm\gamma+1/3)/(2H+1)$ on $[\pi/2-1/8,\pi/2+1/8]$ with $c=(\xi/(4\alpha))^3/16$. By~\eqref{eq:reference-paths} and $r_1^2\dot\varphi_1=h$, $(y_1(1),\dot y_1(1))=((0,h^2),(-1,\sqrt{1-h^2})/h)$. By~\eqref{eq:modified-profile} and~\eqref{eq:retrograde-ray-velocity}, the modified orbit at time $1-2\pi/(3(H+1))$ has position $(0,R(\pi/2))$ and velocity $\boldsymbol w(R(\pi/2),R'(\pi/2))$.
		\par By~\eqref{eq:ray-launch-clock}, $|u_0|\le |u_r-e\sin u_r|+|t_r|a^{-3/2}+e\le\pi+2+e<7$. Compute $u_0$ as follows.
		\begin{enumerate}
			\item For $p=1,2,\ldots$, enclose $1-e$ in a dyadic interval $[l,r]$ of width at most $2^{-p}$. Stop at the first $p$ with $0<l$ and $r\le2l$.
			\item Apply Claim~\ref{cl:bisect-root} on $[-7,7]$ with derivative lower bound $l$ to
			\[
			u\mapsto u-e\sin u-u_r+e\sin u_r+t_r\operatorname{sgn}(L)a^{-3/2}
			\]
			from~\eqref{eq:ray-launch-clock}.
		\end{enumerate}
		The first step terminates because
		\[
		r-l\le(1-e)/3\ \Longrightarrow\ 2(1-e)/3\le l\le1-e\le r\le4(1-e)/3 .
		\]
		Evaluate~\eqref{eq:kepler-state} at $u=u_0$ to obtain $(x(0),\dot x(0))$ for $x=y_1$ and for the modified orbit. Here $a=1$ for $y_1$ and $a=(1+H^{-1})^{-2/3}$ for the modified orbit. For $y_1$, $L=h$. For the modified orbit, Claims~\ref{cl:radial-perturbation} and~\ref{cl:launch-velocity} give
		\[
		|L|=(h^{-2}+d)^{-1/2}+O(PH^{-2})=(1+o(1))h.
		\]
		Thus, $|L|\ge h/2$, and
		\begin{equation*}
			1-e=L^2/(a(1+e))\ge(h/2)^2/2=h^2/8.
		\end{equation*}
		The denominator of $\dot x$ in~\eqref{eq:kepler-state} then satisfies
		\begin{equation*}
			(1-e\cos u_0)^{-1}\le(1-e)^{-1}\le P.
		\end{equation*}
		By $1-e\ge h^2/8$, $\alpha\le2^b$, $h^{-1}\le\xi^{-2}$ and~\eqref{eq:ray-width}, the reciprocals of $1-e$, of $c=(\xi/(4\alpha))^3/16$, of $h$ and of $\vartheta_+-\vartheta_-$ satisfy
		\begin{equation}\label{eq:launch-slope-inverses}
			\max\{(1-e)^{-1},\,16(4\alpha/\xi)^3,\,h^{-1},\,|\vartheta_+-\vartheta_-|^{-1}\}
			\le H^{O(1)}.
		\end{equation}
		For a square root use
		\[
		|\sqrt v-\sqrt u|\le\sqrt{v-u}\quad(0\le u\le v).
		\]
		Let $K=H^{O(1)}\ge2$ bound the absolute values of all operands, of all reciprocals taken (Claim~\ref{cl:ray-branch} and~\eqref{eq:launch-radius-positive} bound those of $1+\cos u$ and $R(\pi/2)$), and of the quantities in~\eqref{eq:launch-slope-inverses}. For two intervals of width $w\le1/(2K)$ enclosing two operands, let $u,u'$ lie in the first and $v,v'$ in the second. Then
		\begin{subequations}\label{eq:launch-operation-width}
			\begin{equation}
				|uv-u'v'|\le |u|\,|v-v'|+|v'|\,|u-u'|\le2(K+1)w.
			\end{equation}
			For a reciprocal, $\min(|u|,|u'|)\ge1/(2K)$ gives
			\begin{equation}
				|u^{-1}-(u')^{-1}|=\frac{|u-u'|}{|uu'|}\le4K^2w.
			\end{equation}
		\end{subequations}
		The sum and difference have width $\le2w$. For $f\in\{\sin,\cos,\arctan\}$ and $u\in\mathbb R$, $|f'(u)|\le1$.
		The computation consists of a fixed number $s$ of stages, each an arithmetic operation, a square root, $\sin$, $\cos$, $\arctan$, or an application of Claim~\ref{cl:bisect-root}. Let $w_j$ be the largest width of an enclosing interval after $j$ stages, where the input intervals have width $w_0\le2^{-p}$ and each stage enlarges its output interval by at most $2^{-p}$. By~\eqref{eq:launch-operation-width}, the square-root bound and Claim~\ref{cl:bisect-root}, for $w_j\le1/(2K)$,
		\begin{equation}\label{eq:launch-enclosure-recurrence}
			w_{j+1}\le4K^2\sqrt{w_j}+2^{-p}\quad(0\le j<s).
		\end{equation}
		For $0\le j<s$, insert $w_j\le64K^4\,2^{-p/2^j}$ in~\eqref{eq:launch-enclosure-recurrence}. The right side of~\eqref{eq:launch-enclosure-recurrence} is then at most
		\[
		(32K^4+1)2^{-p/2^{j+1}}\le64K^4\,2^{-p/2^{j+1}}.
		\]
		Thus,
		\begin{equation}\label{eq:launch-working-bits}
			p\ge2^s\!\left(6\log_2 H+\log_2(128K^5)\right)
			\ \Longrightarrow\ \max_{0\le j\le s}w_j\le64K^4\,2^{-p/2^s}\le H^{-6}/(2K).
		\end{equation}
		To compute $\widetilde z$ of~\eqref{eq:round-launch-coordinate} for $z=\mu$ and for the eight coordinates $z$ of Appendix~\ref{app:launch}, use the following stopping rule.
		\begin{enumerate}
			\item For $p=1,2,4,\ldots$, enclose each such $z$ by evaluating the formulas listed at the start of this proof on intervals, enlarging each output interval by $2^{-p}$. If a denominator interval contains zero, continue to the next $p$. Stop when every output interval has width at most $H^{-6}$.
			\item Apply~\eqref{eq:round-launch-coordinate} to each enclosure.
		\end{enumerate}
		By~\eqref{eq:launch-working-bits}, step 1 stops at some $p=O(\log H)$ since $s$ is fixed and $\log K=O(\log H)$. Claim~\ref{cl:bisect-root} and~\eqref{eq:elementary-series-cost} use $O(\log H)$ halvings and terms per evaluation. Since $\log_2H=bs_b^2\le b\lceil\log_2b\rceil^2$ and $b=O(n^4)$ by Lemma~\ref{cl:grid-integer-output}, this is polynomial bit time.
	\end{proof}
	\subsection[Proof of Lemma~\ref*{cl:orb-passage}]{Proof of Lemma~\ref{cl:orb-passage}}\label{app:passage}
	Let $\widetilde x_i$ solve~\eqref{eq:motion} with the masses $\widetilde m_i$ and initial data of Appendix~\ref{app:launch}. Define $X_i=\widetilde x_i-\widetilde x_3$ for $i=1,2$ and $M=\widetilde m_1+\widetilde m_2$. Since $\mu\ge\alpha/(144H^5h^3)\ge H^{-5}$  by the bounds following~\eqref{eq:return-launch}, $\widetilde m_1=H^{-6}$ and $|\widetilde m_2-\mu|\le H^{-6}$ by~\eqref{eq:round-launch-coordinate}, $|M-\mu|/\mu\le2H^{-6}/\mu\le2/H$.
	Since $\widetilde m_3=1$, subtracting body~3's acceleration in~\eqref{eq:motion} gives, for $i=1,2$,
	\begin{equation}\label{eq:relative-force}
		\ddot X_i+g(X_i)=(-1)^i\widetilde m_{3-i}\,g(X_1-X_2)-\widetilde m_i\,g(X_i)-\widetilde m_{3-i}\,g(X_{3-i}).
	\end{equation}
	Fix $x\in\mathbb R^2\setminus\{0\}$ and $v\in\mathbb R^2$ with $\mathcal E_1(x,v)<0$ and $L=x\times v\ne0$. Let $Y$ solve $\ddot Y=-g(Y)$ with $(Y(0),\dot Y(0))=(x,v)$. Lemma~\ref{cl:elliptic-complete} gives $Y$ on $\mathbb R$ with $\|Y(t)\|\le-1/\mathcal E_1(x,v)$. Hence,
	\[
	|(\arg Y)'|=|L|/\|Y\|^2\ge |L|\mathcal E_1(x,v)^2>0.
	\]
	For $\varphi\in\mathbb R$, \eqref{eq:unit-conic} gives the value of $\|Y\|$ at $\arg Y=\varphi$:
	\[
	\rho(\varphi;x,v)=L^2/(1+e_{\rm vec}\cdot n(\varphi)).
	\]
	Let $a=-1/(2\mathcal E_1(x,v))$ and $e=\|-Lv^\perp-x/\|x\|\|$. Assume $1/4\le a\le4$ and $a(1-e)\ge h^2/20$. The derivative orders $j,k$ are integers.
	\begin{claim}\label{cl:radius-differential}$\max_{0\le j,k\le2}\sup_{\varphi\in\mathbb R}\|D_{(x,v)}^j\partial_\varphi^k\rho(\varphi;x,v)\|\le2^{95}h^{-24}$.\end{claim}
	\begin{claimproof}
		Set $r=\|x\|$, $u=x/r$ and $B=1+(-Lv^\perp-u)\cdot n(\varphi)$. By~\eqref{eq:unit-conic} and $L^2=a(1-e^2)$, $\|Y(t)\|$ lies in 
		\[
		[a(1-e),a(1+e)]\subset[h^2/20,8].
		\]
		Thus, $B\ge1-e\ge h^2/80$, $|L|=\sqrt{a(1-e^2)}\le2$ and 
		\[
		\|v\|^2=2/r-1/a\le40/h^2.
		\]
		
		Fix $0\le j,k\le2$ and consider $j$ directional derivatives in $(x,v)$ along unit vectors of $\mathbb R^4$ together with $k$ derivatives $\partial_\varphi$. For a subset $S$ of the $j+k$ differentiations let $\partial_S$ denote their product, with $\partial_\varnothing f=f$. Since $L=x\times v$ and $u=x/r$,
		\begin{subequations}\label{eq:unit-direction-hessian}
			\begin{equation}
				\max\{|L|,\|DL\|,\|D^2L\|\}\le\max\{2,r+\|v\|,2\}\le15/h.
			\end{equation}
			For unit directions $a,b\in\mathbb R^2$, $Du[a]=(I_2-uu^\top)a/r$ gives
			\begin{equation}
				D^2u[a,b]=-\frac{(u\cdot b)Du[a]+(u\cdot a)Du[b]+u(a\cdot Du[b])}{r}.
			\end{equation}
		\end{subequations}
		Thus, $\|D^2u\|\le3/r^2$. Since $\|n^{(k)}\|=1$, the product rule gives
		\[
		\max\{|\partial_S B|,|\partial_S(L^2)|\}\le1+4(15/h)^2+\max\{1,1/r,3/r^2\}\le2^{12}h^{-4}.
		\]
		For $S\ne\varnothing$, Leibniz's rule for $B\rho=L^2$ gives
		\begin{equation}\label{eq:ray-product-derivatives}
			B\partial_S\rho=\partial_S(L^2)-\sum_{F\subsetneq S}\partial_{S\setminus F}B\,\partial_F\rho .
		\end{equation}
		Since $B\ge h^2/80$ and $1+\#\{F:F\subsetneq S\}=2^{|S|}\le16$,~\eqref{eq:ray-product-derivatives} gives
		\begin{subequations}\label{eq:ray-derivatives-bound}
			\begin{equation}
				|\partial_S\rho|\le80h^{-2}\,2^{12}h^{-4}\,16\max\{1,\max_{F\subsetneq S}|\partial_F\rho|\} .
			\end{equation}
			Starting at $|\partial_\varnothing\rho|=\rho\le8$, induction on $|S|$ gives
			\begin{equation}
				|\partial_S\rho|\le8(2^{23}h^{-6})^{|S|}\le2^{95}h^{-24}.\qedhere
			\end{equation}
		\end{subequations}
	\end{claimproof}
	For $\tau\in\mathbb R$ let $\phi_\tau(x,v)=(Y(\tau),\dot Y(\tau))$. Assume $1/4\le a\le4$, $a(1-e)>h^2/20$ and $e>1/8$. Let $E=\mathcal E_1(x,v)$ and $L=x\times v$. Let $u_\tau$ be a continuous function of $\tau$ for which~\eqref{eq:kepler-state} holds at $Y(\tau)$ with $p=e_{\rm vec}/e$, and set $\mathcal M=u_0-e\sin u_0$.
	Derivatives with respect to $(x,v)$ below are taken with $u_0,u_\tau$ chosen continuously in $(x,v)$ near the given state. Integrating $(d/dt)(u-e\sin u)=\operatorname{sgn}(L)a^{-3/2}$ of Claim~\ref{cl:kepler-rates} from $0$ to $\tau$ and using $a=-1/(2E)$ gives
	\begin{equation}\label{eq:kepler-anomaly-rate}
		u_\tau-e\sin u_\tau=\mathcal M+\tau\operatorname{sgn}(L)(-2E)^{3/2}.
	\end{equation}
	Consider two states $(x,v)$ with $\mathcal E_1(x,v)<0$ and $x\times v\ne0$, with the same sign of $x\times v$, and let $\Delta$ denote the value at the second state minus the value at the first. At each state let $p=e_{\rm vec}/e$ and let $\mathcal M=u-e\sin u$ for a real $u$ satisfying~\eqref{eq:kepler-state}. Assume $1/4\le a\le4$ and $0<e\le1-d$ for both states, with $0<d<1$. Set $B=|\Delta a|+|\Delta e|+\|\Delta p\|+|\Delta\mathcal M|$.
	\begin{claim}\label{cl:elements-to-state}$\max\{d\|\Delta x\|/22,\ d^3\|\Delta v\|/14\}\le B$.\end{claim}
	\begin{claimproof}
		For $0\le t\le1$ set $(a,e,p,\mathcal M)(t)=(a,e,p,\mathcal M)(0)+t(\Delta a,\Delta e,\Delta p,\Delta\mathcal M)$. Since 
		\[
		1-e(t)\cos u\ge d
		\]
		and $|e(t)\sin u|\le1$, $u\mapsto u-e(t)\sin u$ increases onto $\mathbb R$. Let $u(t)$ solve $u-e(t)\sin u=\mathcal M(t)$. For $q=\sqrt{1-e^2}\ge d$, differentiation gives
		\begin{subequations}\label{eq:element-path-rates}
			\begin{equation}
				(1-e\cos u)u'=\mathcal M'+e'\sin u,\quad |u'|\le B/d.
			\end{equation}
			Differentiating $q^2=1-e^2$ gives
			\begin{equation}
				|q'|=|ee'|/q\le B/d.
			\end{equation}
		\end{subequations}
		Let $x(t),v(t)$ be the right sides of~\eqref{eq:kepler-state} at $(a,e,p,u)(t)$; at $t=0,1$ they are the two states. The matrix $C=(p,p^\perp)$ satisfies $C^\top C=\|p\|^2I_2$, $\|p(t)\|\le(1-t)+t=1$ and $\|C'\|=\|p'\|\le B$. The vectors $(\cos u-e,q\sin u)^\top$ and $(-\sin u,q\cos u)^\top$ have norms $1-e\cos u\le2$ and $\sqrt{1-e^2\cos^2u}\le1$. By~\eqref{eq:element-path-rates},
		\begin{subequations}\label{eq:element-column-rates}
			\begin{equation}
				\|(\cos u-e,q\sin u)'\|\le |u'|+|e'|+|q'|\le3B/d.
			\end{equation}
			Also,
			\begin{equation}
				\|(-\sin u,q\cos u)'\|\le|u'|+|q'|\le2B/d.
			\end{equation}
		\end{subequations}
		For $w=1/(\sqrt a(1-e\cos u))$ the product rule gives
		\begin{equation}\label{eq:conic-speed-factor}
			|w'|\le4B/d+2(B+B/d)/d^2\le8B/d^3 .
		\end{equation}
		By~\eqref{eq:kepler-state}, $w\le2/d$ and~\eqref{eq:element-column-rates}--\eqref{eq:conic-speed-factor},
		\begin{subequations}\label{eq:conic-state-segment}
			\begin{equation}
				\|\Delta x\|\le\int_0^1 (2B+8B+12B/d)\,dt\le22B/d.
			\end{equation}
			For the velocity,
			\begin{equation}
				\|\Delta v\|\le\int_0^1(8B/d^3+2B/d+4B/d^2)\,dt\le14B/d^3 .\qedhere
			\end{equation}
		\end{subequations}
	\end{claimproof}
	Let $(x,v)$ again satisfy the assumptions made before~\eqref{eq:kepler-anomaly-rate}, and let $D$ denote differentiation with respect to $(x,v)$.
	\begin{claim}\label{cl:element-derivatives}$\max_{J\in\{E,a,e,L,e_{\rm vec},e_{\rm vec}/e,\,a(1-e),\,\mathcal M\}}\|DJ\|\le 2^{22}h^{-4}$.\end{claim}
	\begin{claimproof}
		Let $(\delta x,\delta v)\in\mathbb R^4$ be a unit vector and write $\delta J=DJ[(\delta x,\delta v)]$.  By~\eqref{eq:kepler-specific-energy},
		\begin{equation*}
			|\delta E|=\left|v\cdot\delta v+(x\cdot\delta x)/\|x\|^3\right|\le\|v\|+\|x\|^{-2}.
		\end{equation*}
		Differentiate $a=-1/(2E)$.
		\begin{equation*}
			|\delta a|=2a^2|\delta E|.
		\end{equation*}
		Differentiating $x\times v$ gives
		\begin{equation*}
			|\delta L|\le\|x\|+\|v\|.
		\end{equation*}
		Differentiating $e_{\rm vec}=-Lv^\perp-x/\|x\|$ gives
		\begin{equation*}
			\|\delta e_{\rm vec}\|\le|\delta L|\|v\|+|L|+\|x\|^{-1}.
		\end{equation*}
		Since $h^2/20\le\|x\|\le8$, $\|v\|\le7/h$ and $|L|\le2$ by the proof of Claim~\ref{cl:radius-differential},
		\begin{equation}\label{eq:four-element-bounds}
			(h^4|\delta E|,h^4|\delta a|,h|\delta L|,h^2\|\delta e_{\rm vec}\|)
			\in[0,407]\times[0,13024]\times[0,15]\times[0,127].
		\end{equation}
		For $p=e_{\rm vec}/e$, $e=\|e_{\rm vec}\|$ and $\|I_2-pp^\top\|=1$,
		\begin{subequations}\label{eq:derived-element-bounds}
			\begin{equation}
				|\delta e|=|p\cdot\delta e_{\rm vec}|\le\|\delta e_{\rm vec}\|.
			\end{equation}
			For $p$,
			\begin{equation}
				\|\delta p\|=e^{-1}\|(I_2-pp^\top)\delta e_{\rm vec}\|\le e^{-1}\|\delta e_{\rm vec}\|.
			\end{equation}
			For $a(1-e)$,
			\begin{equation}
				|\delta(a(1-e))|=|(1-e)\delta a-a\delta e|\le(1-e)|\delta a|+a|\delta e|.
			\end{equation}
		\end{subequations}
		Define $r=\|x\|$. From $r=a(1-e\cos u_0)$ by~\eqref{eq:kepler-state} and $\dot u_0=\operatorname{sgn}(L)/(r\sqrt a)$ by Claim~\ref{cl:kepler-rates}, where $\dot u_0$ and $\dot r$ denote $(d/d\tau)u_\tau$ and $(d/d\tau)\|Y(\tau)\|$ at $\tau=0$, we obtain
		\[
		e(\cos u_0,\sin u_0)=\big(1-r/a,\operatorname{sgn}(L)(x\cdot v)/\sqrt a\big).
		\]
		Here $x\cdot v=r\dot r=ra e\sin u_0\,\dot u_0$. Using $a\ge1/4$, $r/a\le2$ and $|x\cdot v|/\sqrt a\le1$,
		\begin{subequations}\label{eq:launch-anomaly-components}
			\begin{equation}
				|\delta(1-r/a)|\le a^{-1}+ra^{-2}|\delta a|\le4+8|\delta a|.
			\end{equation}
			For the second coordinate,
			\begin{equation}
				\left|\delta\frac{x\cdot v}{\sqrt a}\right|\le\frac{r+\|v\|}{\sqrt a}
				+\frac{|x\cdot v|}{2a^{3/2}}|\delta a|\le2(r+\|v\|)+2|\delta a|.
			\end{equation}
		\end{subequations}
		The scalar product of $\delta\big(e(\cos u_0,\sin u_0)\big)$ with $(-\sin u_0,\cos u_0)$ is $e\,\delta u_0$. Equations~\eqref{eq:four-element-bounds} and~\eqref{eq:launch-anomaly-components} give
		\begin{subequations}\label{eq:initial-mean-derivative}
			\begin{equation}
				e|\delta u_0|\le4+2(8+7/h)+10\cdot13024h^{-4}<2^{17}h^{-4}.
			\end{equation}
			Differentiating $\mathcal M=u_0-e\sin u_0$ and using $e>1/8$ gives
			\begin{equation}
				|\delta\mathcal M|\le 2|\delta u_0|+|\delta e|
				\le 2\cdot8\cdot2^{17}h^{-4}+127h^{-2}<2^{22}h^{-4}.
			\end{equation}
		\end{subequations}
		Since $0<h<1$ and $e>1/8$, \eqref{eq:four-element-bounds} and~\eqref{eq:derived-element-bounds} give
		\[
		\begin{aligned}
			&h^4\max_{J\in\{E,a,e,L,e_{\rm vec},e_{\rm vec}/e,\,a(1-e)\}}\|DJ\|\\
			&\hspace{1em}\le\max\{13024,8\cdot127,13024+4\cdot127\}<2^{22}.
		\end{aligned}
		\]
		For $J=\mathcal M$, \eqref{eq:initial-mean-derivative} gives $h^4\|D\mathcal M\|<2^{22}$.
	\end{claimproof}
	Fix $\tau\in\mathbb R$.
	\begin{claim}\label{cl:flow-velocity}$\|D\dot Y(\tau)\|\le 2^{48}h^{-10}(1+|\tau|)$.\end{claim}
	\begin{claimproof}
		Set $d=h^2/80$. Since $a(1-e)>h^2/20$ and $a\le4$, $1-e>d$. By Claim~\ref{cl:orb-elements} and $a=L^2/(1-e^2)$, \mbox{$a,e,p=e_{\rm vec}/e$} at $\phi_\tau(x,v)$ equal their values at $(x,v)$. Let $\mathcal M_\tau=u_\tau-e\sin u_\tau$, which is given by~\eqref{eq:kepler-anomaly-rate}. As \mbox{$\sqrt{-2E}=1/\sqrt a\le2$}, Claim~\ref{cl:element-derivatives} gives
		\[
		\|Da\|+\|De\|+\|Dp\|+\|D\mathcal M_\tau\|\le (4+6|\tau|)2^{22}h^{-4}.
		\]
		Suppose first $1/4<a<4$. Let $z=(x,v)$ and fix $w\in\mathbb R^4$ with $\|w\|_2=1$. Let $\dot Y(\tau;z)$ denote $\dot Y(\tau)$ for the initial state $z$. Let $B(t)$ be the quantity $B$ of Claim~\ref{cl:elements-to-state} for the two states $\phi_\tau(z)$ and $\phi_\tau(z+tw)$. That claim and the bound on $\|Da\|+\|De\|+\|Dp\|+\|D\mathcal M_\tau\|$ give
		\begin{equation}\label{eq:flow-velocity-product}
			\|D_z\dot Y(\tau;z)[w]\|\le\frac{14}{d^3}\lim_{t\to0}\frac{B(t)}{|t|}
			\le14(80/h^2)^3(4+6|\tau|)2^{22}h^{-4}
			\le2^{48}h^{-10}(1+|\tau|).
		\end{equation}
		At $a\in\{1/4,4\}$ take $z_\lambda=(\lambda x,v/\sqrt\lambda)$ with $1/4<\lambda a<4$ and $\lambda a(1-e)>h^2/20$. Such $\lambda$ exist arbitrarily close to $1$ since $a(1-e)>h^2/20$. Then $(E_\lambda,a_\lambda,e_\lambda)=(E/\lambda,\lambda a,e)$. Since $1-e\cos u_\tau>0$, the implicit function theorem applied to~\eqref{eq:kepler-anomaly-rate}, together with~\eqref{eq:kepler-state}, shows that $D_z\dot Y(\tau;\cdot)$ is continuous. Hence~\eqref{eq:flow-velocity-product} at $z_\lambda$ gives
		\begin{equation}\label{eq:flow-derivative-endpoints}
			\|D_z\dot Y(\tau;z)[w]\|=\lim_{\lambda\to1}\|D_z\dot Y(\tau;z_\lambda)[w]\|\le2^{48}h^{-10}(1+|\tau|).\qedhere
		\end{equation}
	\end{claimproof}
	Because $D_xY(0)=\operatorname{diag}(1,1)$ and $D_vY(0)=0$, integrating $\partial_\tau DY(\tau)=D\dot Y(\tau)$ in $\tau$ with Claim~\ref{cl:flow-velocity} gives
	\begin{equation}\label{eq:passage-flow}
		\max\{\|D_xY(\tau)-\operatorname{diag}(1,1)\|,\|D_vY(\tau)\|\}
		\le 2^{48}h^{-10}\int_0^{|\tau|}(1+t)\,dt=2^{48}h^{-10}(|\tau|+\tau^2/2).
	\end{equation}
	For real $a\le s$ and a $C^2$ path $z:[a,s]\to\mathbb R^2\setminus\{0\}$, suppose $\phi_{s-t}(z(t),\dot z(t))$ exists for all $a\le t\le s$.
	The Alekseev--Gr\"obner formula~\cite[Thm.~I.14.5]{hnw}, applied to the system $(\dot x,\dot v)=(v,-g(x))$ and its perturbed solution $(z,\dot z)$, gives
	\begin{equation}\label{eq:passage-variation}
		\binom{z(s)}{\dot z(s)}-\phi_{s-a}(z(a),\dot z(a))
		=\int_a^s D_v\phi_{s-t}(z(t),\dot z(t))\big(\ddot z(t)+g(z(t))\big)\,dt .
	\end{equation}
	
	For $z=(x,v)$ with $\mathcal E_1(x,v)<0$ and $x\times v\ne0$ let $a=-1/(2\mathcal E_1(x,v))$, $e=\|e_{\rm vec}\|$ and $L=x\times v$. Consider the conditions
	\begin{equation}\label{eq:segment-entry}
		(a,a(1-e),e,|L|)\in[1/2,2]\times(h^2/10,\infty)\times(1/4,1)\times[h/4,\infty).
	\end{equation}
	Consider also the weaker conditions
	\begin{equation}\label{eq:segment-outer}
		(a,a(1-e),e,|L|)\in[1/4,4]\times(h^2/20,\infty)\times(1/8,1)\times[h/8,\infty).
	\end{equation}
	\begin{technicallemma}\label{lm:state-segment}
		Suppose $z$ satisfies~\eqref{eq:segment-entry} and $\|z'-z\|\le2^{-27}h^6$ with $z'\in\mathbb R^4$. For every $t\in[0,1]$, $w=(1-t)z+tz'$ satisfies
		\[
		(a(w),a(w)(1-e(w)),e(w),|L(w)|)\in(1/4,4)\times(h^2/20,\infty)\times(1/8,1)\times(h/8,\infty).
		\]
		Each $J$ in Claim~\ref{cl:element-derivatives} satisfies $\|J(w)-J(z)\|\le2^{22}h^{-4}\|z'-z\|$, where $\mathcal M(w)$ is chosen continuous in $t\in[0,1]$.
	\end{technicallemma}
	\begin{proof}
		For $0\le t\le1$ let $w_t=(x_t,v_t)=(1-t)z+tz'$. Let $U$ be the interior in $\mathbb R^4$ of the states satisfying~\eqref{eq:segment-outer}, and define $t_{\partial} = \inf(\{t\in[0,1]:w_t\notin U\}\cup\{1\})$. Since $w_0\in U$, $t_{\partial}>0$. For $0\le t<t_{\partial}$, Claim~\ref{cl:element-derivatives} gives
		\begin{equation}\label{eq:segment-element-increment}
			\|J(w_t)-J(z)\|\le\int_0^t\|DJ(w_s)\|\,\|z'-z\|\,ds
			\le2^{22}h^{-4}\|z'-z\|\le h^2/32 .
		\end{equation}
		By~\eqref{eq:segment-entry}, $1-e(z)>h^2/20$. Since $\|x_t\|\ge a(w_t)(1-e(w_t))>h^2/20$ and $a(w_t)\le4$ for $t<t_{\partial}$,
		\begin{equation}\label{eq:segment-exit-energy}
			\|x_{t_{\partial}}\|=\lim_{t\uparrow t_{\partial}}\|x_t\|\ge h^2/20,\quad
			\mathcal E_1(w_{t_{\partial}})=\lim_{t\uparrow t_{\partial}}\frac{-1}{2a(w_t)}\le-1/8 .
		\end{equation}
		By~\eqref{eq:segment-exit-energy} and $\liminf_{t\uparrow t_{\partial}}e(w_t)\ge1/8$, the functions $\mathcal E_1,a,L,e_{\rm vec},e,e_{\rm vec}/e$ of $w_t$ extend continuously to $t=t_\partial$. For
		\[
		0\le s\le t<t_{\partial}
		\]
		$\mathcal M(w_t)$, chosen continuously in $t$, satisfies
		\[
		|\mathcal M(w_t)-\mathcal M(w_s)|\le 2^{22}h^{-4}(t-s)\|z'-z\|.
		\]
		Hence $\mathcal M(w_t)$ has a limit as $t\uparrow t_\partial$, which defines $\mathcal M(w_{t_\partial})$. For $0\le t\le t_{\partial}$,~\eqref{eq:segment-element-increment} gives
		\begin{subequations}\label{eq:segment-strict-margins}
			\begin{equation}
				1/4<1/2-h^2/32\le a(w_t)\le2+h^2/32<4.
			\end{equation}
			For $a(1-e)$,
			\begin{equation}
				a(w_t)(1-e(w_t))>h^2/10-h^2/32>h^2/20.
			\end{equation}
			For $e$,
			\begin{equation}
				1/8<1/4-h^2/32<e(w_t)<1-h^2/20+h^2/32<1.
			\end{equation}
			For $L$,
			\begin{equation}
				|L(w_t)|\ge h/4-h^2/32>h/8 .
			\end{equation}
		\end{subequations}
		By~\eqref{eq:segment-strict-margins}, $w_{t_{\partial}}\in U$. If the closed set $\{t\in[0,1]:w_t\notin U\}$ were nonempty, its minimum would be $t_\partial$, contradicting $w_{t_\partial}\in U$; hence it is empty. Equation~\eqref{eq:segment-element-increment} now holds for $0\le t\le1$.
	\end{proof}
	
	Since $2^{27}h^{-6}PH^{-2}=H^{-2+o(1)}<1$, the hypothesis $\|z'-z\|\le2^{-27}h^6$ of Lemma~\ref{lm:state-segment} holds whenever $\|z'-z\|\le PH^{-2}$.
	Fix a time with $X_1/\|X_1\|=-X_2/\|X_2\|$, called the start of the passage. For $i=1,2$ let $Y_i$ solve $\ddot Y_i=-g(Y_i)$ with the state $(X_i,\dot X_i)$ at the start of the passage. Suppose $Y_1/\|Y_1\|=Y_2/\|Y_2\|$ at some later time, let $s$ denote time measured from the first such time, and let $v=\arg Y_1(0)$. Define
	\begin{subequations}\label{eq:passage-data}
		\begin{equation}
			D=\|Y_1(0)\|-\|Y_2(0)\|.
		\end{equation}
		\begin{equation}
			U=\dot Y_1(0)-\dot Y_2(0).
		\end{equation}
		For $U\ne0$ define
		\begin{equation}
			n_\perp=n(v)-(n(v)\cdot U)U/\|U\|^2 .
		\end{equation}
	\end{subequations}
	For nonzero $x,y\in\mathbb R^2$, let $u=\min_{k\in\mathbb Z}|\arg x-\arg y-2\pi k|\in[0,\pi]$. Expansion of the squared norms gives
	\begin{equation}\label{eq:normalized-distance}
		\|x-y\|^2=(\|x\|-\|y\|)^2+\|x\|\,\|y\|\left\|\frac{x}{\|x\|}-\frac{y}{\|y\|}\right\|^2 .
	\end{equation}
	Since $x/\|x\|$ and $y/\|y\|$ are unit vectors at angle $u$, $\|x/\|x\|-y/\|y\|\|=2\sin(u/2)\ge2u/\pi$. By the triangle inequality, $\|x/\|x\|-y/\|y\|\|\le(|\|x\|-\|y\||+\|x-y\|)/\|y\|\le2\|x-y\|/\|y\|$. Therefore,
	\begin{equation}\label{eq:angular-chord}
		\min_{k\in\mathbb Z}|\arg x-\arg y-2\pi k|
		\le(\pi/2)\|x/\|x\|-y/\|y\|\|\le\pi\|x-y\|/\|y\|.
	\end{equation}
	Let $a\le b$ be real. For continuous paths $x,y:[a,b]\to\mathbb R^2\setminus\{0\}$ take $\arg x$ and $\arg y$ continuous on $[a,b]$ with $|\arg x(a)-\arg y(a)|<\pi$. Suppose $\|x(t)-y(t)\|<\|y(t)\|/2$ for every $t\in[a,b]$.
	\begin{claim}\label{cl:lifted-chord}$|\arg x(t)-\arg y(t)|\le\pi\|x(t)-y(t)\|/\|y(t)\|\quad(t\in[a,b])$.\end{claim}
	\begin{claimproof}
		If $|\arg x(t)-\arg y(t)|=\pi$ for some $t\in[a,b]$, let $t_0$ be the least such $t$. Then~\eqref{eq:angular-chord} gives
		\begin{equation}\label{eq:lift-first-crossing}
			\pi=\min_{k\in\mathbb Z}|\arg x(t_0)-\arg y(t_0)-2\pi k|
			\le\pi\|x(t_0)-y(t_0)\|/\|y(t_0)\|<\pi/2 .
		\end{equation}
		This contradiction shows $\arg x(t)-\arg y(t)\in(-\pi,\pi)$ for all $t\in[a,b]$, so $k=0$ attains the minimum in~\eqref{eq:angular-chord}.
	\end{claimproof}
	For $D\in\R\setminus\{0\}$, $U\in\R^2\setminus\{0\}$ and $v\in\R$ with $n(v)\times U\ne0$, take $n_\perp$ as in~\eqref{eq:passage-data}.
	\begin{claim}\label{cl:linear-impulse}$\displaystyle\int_{\mathbb R}g(Dn(v)+sU)\,ds=\frac{2n_\perp}{D\|n_\perp\|^2\|U\|}$.\end{claim}
	\begin{claimproof}
		Set $t=s+D(n(v)\cdot U)/\|U\|^2$ and $A=Dn_\perp\ne0$. Then $Dn(v)+sU=A+tU$ and $A\cdot U=0$, so
		\[
		\int_{\mathbb R}\|g(A+tU)\|\,dt
		=\int_{\mathbb R}\frac{dt}{\|A\|^2+t^2\|U\|^2}=\frac{\pi}{\|A\|\|U\|}.
		\]
		Since $A\cdot U=0$, differentiation gives
		\begin{equation}\label{eq:chord-force-primitive}
			\frac{d}{dt}\left(\frac{tA/\|A\|^2-U/\|U\|^2}{\sqrt{\|A\|^2+t^2\|U\|^2}}\right)
			=\frac{A+tU}{(\|A\|^2+t^2\|U\|^2)^{3/2}}=g(A+tU).
		\end{equation}
		Integrating~\eqref{eq:chord-force-primitive} over $[-R,R]$ and letting $R\to\infty$ gives
		\begin{equation}\label{eq:straight-force-vector}
			\int_{\mathbb R}g(A+tU)\,dt
			=\frac{A}{\|A\|^2}\lim_{R\to\infty}\frac{2R}{\sqrt{\|A\|^2+R^2\|U\|^2}}
			=\frac{2n_\perp}{D\|n_\perp\|^2\|U\|}.\qedhere
		\end{equation}
	\end{claimproof}
	Let $D,s,v\in\mathbb R$ and $U\in\mathbb R^2$.
	\begin{claim}\label{cl:passage-line}$(1+\|U\|)\|D\,n(v)+sU\|\ge(|D|+|s|)|n(v)\times U|$.\end{claim}
	\begin{claimproof}
		Since $n(v)\times n(v)=U\times U=0$, $\|n(v)\|=1$ and $|x\times y|\le\|x\|\,\|y\|$,
		\begin{equation}
			(|D|+|s|)|n(v)\times U|
			=|(D\,n(v)+sU)\times U|+|n(v)\times(D\,n(v)+sU)|
			\le(1+\|U\|)\|D\,n(v)+sU\|.\qedhere
		\end{equation}
	\end{claimproof}
	For $i=1,2$ let $L_i=Y_i(0)\times\dot Y_i(0)$ and assume that $(Y_i(0),\dot Y_i(0))$ satisfies~\eqref{eq:segment-entry}. Assume also $L_1>0>L_2$ and
	\begin{subequations}\label{eq:passage-entry}
		\begin{equation}
			|D|\in[(PH^3)^{-1},P/H].
		\end{equation}
		\begin{equation}
			M\le PH^{-5}.
		\end{equation}
	\end{subequations}
	Let $\psi=\arg Y_1-\arg Y_2$ be continuous with $\psi(0)=0$, and let $\psi_X=\arg X_1-\arg X_2$ be continuous and equal to $\psi$ at the start of the passage. Since $(d/ds)\arg Y_i=L_i/\|Y_i\|^2$ and  $L_1>0>L_2$, $\dot\psi=\sum_i|L_i|/\|Y_i\|^2>0$. Since $\psi\in\pi+2\pi\mathbb Z$ at the start of the passage and $\psi\notin2\pi\mathbb Z$ between it and $s=0$, the start of the passage is $s=\psi^{-1}(-\pi)$.
	Since $Y_i(0)=\|Y_i(0)\|n(v)$, $n(v)\times\dot Y_i(0)=L_i/\|Y_i(0)\|$. With $|L_i|\ge h/4$ and $\|Y_i(0)\|\le a(1+e)\le4$ from~\eqref{eq:segment-entry},
	\begin{equation}\label{eq:passage-transverse}
		|n(v)\times U|=|L_1|/\|Y_1(0)\|+|L_2|/\|Y_2(0)\|\ge h/8 .
	\end{equation}
	
	By~\eqref{eq:return-launch}, $b>21n$ gives $h<\xi\le2^{-b}<2^{-25}$.
	By~\eqref{eq:segment-entry}, $a(1-e)\le\|Y_i\|\le a(1+e)$ from~\eqref{eq:unit-conic}, $L_i^2=a(1-e^2)$ and Claim~\ref{cl:kepler-rates}, $h^2/10\le\|Y_i\|\le4$, $\|\dot Y_i\|\le\sqrt{20}/h$ and $|L_i|\le\sqrt2$. For $|s|\le h^5$,
	\begin{subequations}\label{eq:passage-window-scales}
		\begin{equation}
			\|Y_i(s)-Y_1(0)\|\le |D|+h^5\sqrt{20}/h<h^2/20.
		\end{equation}
		Hence the segment from $Y_1(s)$ to $Y_2(s)$ lies in the ball $\|x-Y_1(0)\|\le h^2/20$, on which $\|x\|\ge h^2/10-h^2/20$ and therefore
		\begin{equation}
			\sup_{\|x-Y_1(0)\|\le h^2/20}\|Dg(x)\|\le2(20/h^2)^3<2^{14}h^{-6}.
		\end{equation}
	\end{subequations}
	The bounds $\|\dot Y_i\|\le\sqrt{20}/h$ give $1+\|U\|\le10/h$. By~\eqref{eq:passage-transverse},
	\begin{equation}\label{eq:chord-coefficient}
		2^{14}h^4(1+\|U\|)^2\le100\cdot2^{14}h^2<h/16\le|n(v)\times U|/2.
	\end{equation}
	Since $h^{-1}\le\xi^{-2}$ by the bounds following~\eqref{eq:mass-gap-ratio}, $h^{-5}\le P$. By $\dot\psi=\sum_i|L_i|/\|Y_i\|^2$, $|L_i|\le\sqrt2$ and $\|Y_i\|\ge h^2/10$,
	\begin{equation}\label{eq:central-window}
		\sup_{|s|\le h^5}|\psi(s)|\le h^5\sum_{i=1}^2\sup_{t\in\mathbb R}|L_i|/\|Y_i(t)\|^2\le200\sqrt2\,h<\pi/4 .
	\end{equation}
	For $L\ge0$ and $a>0$ with $La^2\le1$, take a $C^2$ path $y:[-a,a]\to\mathbb R^2$ with $\|y''(t)\|\le L\|y(t)\|$ for $|t|\le a$. Fix $s\in[-a,a]$.
	\begin{claim}\label{cl:chord-remainder}$\|y(s)-y(0)-s y'(0)\|\le Ls^2(\|y(0)\|+|s|\,\|y'(0)\|)$.\end{claim}
	\begin{claimproof}
		Let $R=\max_{|t|\le|s|}\|y(t)\|$. For $|t|\le|s|$, two integrations give
		\[
		\|y(t)-y(0)-t y'(0)\|
		=\left\|\int_0^t(t-u)y''(u)\,du\right\|\le Lt^2R/2 .
		\]
		Taking the maximum over $t$ gives $(1-Ls^2/2)R\le\|y(0)\|+|s|\|y'(0)\|$. At $t=s$,
		\begin{equation}\label{eq:chord-taylor-end}
			\|y(s)-y(0)-sy'(0)\|
			\le\frac{Ls^2}{2-Ls^2}(\|y(0)\|+|s|\|y'(0)\|)
			\le Ls^2(\|y(0)\|+|s|\|y'(0)\|).\qedhere
		\end{equation}
		
	\end{claimproof}
	For $Y_1,Y_2$ under the assumptions stated with~\eqref{eq:passage-entry}, fix $|s|\le h^5$.
	\begin{claim}\label{cl:passage-chord}$\|(Y_1-Y_2)(s)-Dn(v)-sU\|\le\min\{\|Dn(v)+sU\|/2,Ps^2(|D|+|s|)\}$.\end{claim}
	\begin{claimproof}
		For $y=Y_1-Y_2$,~\eqref{eq:passage-window-scales} gives $\|y''\|=\|g(Y_2)-g(Y_1)\|\le2^{14}h^{-6}\|y\|$. Since 
		\[
		2^{14}h^{-6}(h^5)^2=2^{14}h^4<1
		\]
		by~\eqref{eq:chord-coefficient}, Claim~\ref{cl:chord-remainder} gives
		\begin{equation}\label{eq:passage-chord-taylor}
			\|y(s)-Dn(v)-sU\|\le2^{14}h^{-6}s^2(|D|+\|U\||s|)\le Ps^2(|D|+|s|).
		\end{equation}
		By $|s|\le h^5$, \eqref{eq:chord-coefficient}, \eqref{eq:passage-chord-taylor} and Claim~\ref{cl:passage-line},
		\[
		\begin{aligned}
			\|y(s)-Dn(v)-sU\|&\le2^{14}h^{-6}s^2(|D|+\|U\||s|)\\
			&\le\frac{|n(v)\times U|}{2(1+\|U\|)}(|D|+|s|)\le\tfrac12\|Dn(v)+sU\|.
		\end{aligned}\qedhere
		\]
	\end{claimproof}
	\begin{claim}\label{cl:passage-clearance}$\|Y_1(s)-Y_2(s)\|\ge P^{-1}\min\{1,|D|+|s|\}\quad(\psi^{-1}(-\pi)\le s\le \psi^{-1}(5\pi/4))$.\end{claim}
	\begin{claimproof}
		For $|s|\le h^5$, use Claims~\ref{cl:passage-line} and~\ref{cl:passage-chord} with~\eqref{eq:passage-transverse} and $1+\|U\|\le10/h$ to obtain
		\[
		\|Y_1(s)-Y_2(s)\|\ge\tfrac12\|D\,n(v)+sU\|\ge(|D|+|s|)/P .
		\]
		For $|s|\ge h^5$ in the stated interval, $\dot\psi=\sum_i|L_i|/\|Y_i\|^2$ with $|L_i|\ge h/4$ and $\|Y_i\|\le4$ from~\eqref{eq:segment-entry} gives
		\[
		\dot\psi\ge2(h/4)/4^2=h/32.
		\]
		Integrate from $\psi(0)=0$ and use $-\pi\le\psi(s)\le5\pi/4$:
		\[
		\min_{j\in\mathbb Z}|\psi(s)-2\pi j|\ge\min\{h^6/32,3\pi/4\}.
		\]
		Equation~\eqref{eq:normalized-distance}, $\|Y_i\|\ge h^2/10$ and $\sin t\ge2t/\pi$ on $[0,\pi/2]$ now give
		\begin{equation}
			\|Y_1(s)-Y_2(s)\|\ge2\sqrt{\|Y_1(s)\|\,\|Y_2(s)\|}\,|\sin(\psi(s)/2)|
			\ge\frac{h^2}{5\pi}\min_{j\in\mathbb Z}|\psi(s)-2\pi j|\ge P^{-1}.\qedhere
		\end{equation}
	\end{claimproof}
	Let $f$ be real-valued and $C^2$ on a neighborhood of the states in~\eqref{eq:segment-outer}. Assume that, for each $(x,v)$ satisfying~\eqref{eq:segment-outer},
	\begin{subequations}\label{eq:invariant-bounds}
		\begin{equation}
			f(\phi_t(x,v))=f(x,v)\quad(t\in\mathbb R).
		\end{equation}
		\begin{equation}
			\max\{\|Df(x,v)\|,\|D^2f(x,v)\|\}\le P.
		\end{equation}
	\end{subequations}
	Define $\nabla_v f(x,v)=(\partial_{v_1}f(x,v),\partial_{v_2}f(x,v))^\top$ and $\nabla_x f(x,v)=(\partial_{x_1}f(x,v),\partial_{x_2}f(x,v))^\top$.
	For $i=1,2$ and $\psi^{-1}(-\pi)\le s\le\psi^{-1}(5\pi/4)$, consider the three bounds
	\begin{subequations}\label{eq:passage-state}
		\begin{equation}
			\|\dot X_i(s)-\dot Y_i(s)\|\le PM/|D|,
		\end{equation}
		and
		\begin{equation}
			\|X_i(s)-Y_i(s)\|\le PM(1+|\log|D||+\max(s,0)/|D|),
		\end{equation}
		and
		\begin{equation}
			\|(X_1-X_2)(s)-(Y_1-Y_2)(s)\|\le PH^{-2}\|(Y_1-Y_2)(s)\| .
		\end{equation}
	\end{subequations}
	Let $s_{\rm in}=\psi^{-1}(-\pi)$ and $s_{\rm out}=\min\{s>s_{\rm in}:\psi_X(s)=\pi\}$ when this minimum exists. For $i\in\{1,2\}$ consider
	
	\begin{equation}\label{eq:mutual-force-integral}
		\begin{aligned}
			&\left|\int_{s_{\rm in}}^{s_{\rm out}}\nabla_v f(X_i(s),\dot X_i(s))\cdot g(X_1(s)-X_2(s))\,ds
			-\frac{2\nabla_v f(Y_i(0),\dot Y_i(0))\cdot n_\perp}{D\|n_\perp\|^2\|U\|}\right|\\
			&\hspace{2em}\le P(1+|\log|D||)(1+M/D^2).
		\end{aligned}
	\end{equation}
	For $b\in\{\mathrm{in},\mathrm{out}\}$ define $f_b=f(X_1(s_b),\dot X_1(s_b))$. Consider also the bound
	\begin{equation}\label{eq:orb-impulse}
		\left|f_{\rm out}-f_{\rm in}+
		\frac{2\widetilde m_2\nabla_v f(Y_1(0),\dot Y_1(0))\cdot n_\perp}{\|U\|_2 D\|n_\perp\|_2^2}\right|
		\le P(1+|\log|D||)(M+M^2/D^2).
	\end{equation}
	For body~2 the corresponding bound is~\eqref{eq:orb-impulse} with $f_b=f(X_2(s_b),\dot X_2(s_b))$, with $-\widetilde m_1$ in place of $\widetilde m_2$, and with $\nabla_vf(Y_2(0),\dot Y_2(0))$ in place of $\nabla_vf(Y_1(0),\dot Y_1(0))$.
	
	Let $d>0$, $R\ge0$, and let $j\ge2$ and $0\le k\le j-2$ be integers. Since $s/(d+s)^2\le1/(d+s)$ for $s\ge0$,
	\begin{equation}\label{eq:passage-log-integral}
		\int_0^R\frac{s\,ds}{(d+s)^2}\le\log(1+R/d).
	\end{equation}
	\begin{claim}\label{cl:passage-integral}$\displaystyle\int_0^\infty \frac{s^k\,ds}{(d+s)^j}=d^{k+1-j}\frac{k!(j-k-2)!}{(j-1)!}$.\end{claim}
	\begin{claimproof}
		By~\cite[(5.12.1), (5.12.3)]{dlmf} with parameters $k+1$ and $j-k-1$, $\int_0^\infty t^k(1+t)^{-j}\,dt=k!(j-k-2)!/(j-1)!$. Substitute $s=d\cdot t$.
	\end{claimproof}
	For $-R\le a\le s\le R$,
	\begin{subequations}\label{eq:force-moments}
		\begin{equation}
			\int_a^s\big(1+(d+|t|)^{-2}\big)\,dt\le 2R+2/d.
		\end{equation}
		Since $s-t\le|t|+\max(s,0)$ for $a\le t\le s$, \eqref{eq:passage-log-integral} gives
		\begin{equation}
			\int_a^s(s-t)\big(1+(d+|t|)^{-2}\big)\,dt\le2R^2+2\log(1+R/d)+2\max(s,0)/d.
		\end{equation}
	\end{subequations}
	\begin{technicallemma}\label{cl:orb-passage}
		Assume that $(Y_i(0),\dot Y_i(0))$ satisfies~\eqref{eq:segment-entry} for $i=1,2$, and assume~\eqref{eq:passage-entry} and $L_1>0>L_2$. The solution $(X_1,X_2)$ of~\eqref{eq:relative-force} with $(X_i,\dot X_i)=(Y_i,\dot Y_i)$ at $s=\psi^{-1}(-\pi)$ for $i=1,2$ exists on $[\psi^{-1}(-\pi),\psi^{-1}(5\pi/4)]$, has $X_1,X_2,X_1-X_2\ne0$ there, and satisfies~\eqref{eq:passage-state}. The minimum $s_{\rm out}$ exists and satisfies $\psi^{-1}(3\pi/4)<s_{\rm out}<\psi^{-1}(5\pi/4)$. For each $f$ satisfying~\eqref{eq:invariant-bounds} and $i\in\{1,2\}$, \eqref{eq:mutual-force-integral}, \eqref{eq:orb-impulse} and the bound for body~2 stated after~\eqref{eq:orb-impulse} hold.
	\end{technicallemma}
	\begin{proof}
		Let $S\subset\mathbb R^4$ be the interior of the states satisfying~\eqref{eq:segment-outer}. At $s_{\rm in}=\psi^{-1}(-\pi)$, $(X_i,\dot X_i)=(Y_i,\dot Y_i)\in S$ for $i=1,2$ by~\eqref{eq:segment-entry} at $s=0$ and Claim~\ref{cl:orb-elements}. Consider the condition
		\begin{equation}\label{eq:passage-exit-domain}
			\|(X_1-X_2)-(Y_1-Y_2)\|<\tfrac12\|Y_1-Y_2\| .
		\end{equation}
		Let $(X_1,X_2)$ be defined on its maximal open interval of existence containing $s_{\rm in}$, and let $J$ be the set of times in this interval at which~\eqref{eq:passage-exit-domain} holds and $(X_i,\dot X_i)\in S$ for both $i$. Since $J$ is open and $s_{\rm in}\in J$, set
		\begin{equation}\label{eq:passage-stopping-sup}
			s_+=\sup\{b\in[s_{\rm in},\psi^{-1}(5\pi/4)]:[s_{\rm in},b]\subseteq J\}>s_{\rm in}.
		\end{equation}
		Fix $s_{\rm in}\le s<s_+$ and $i\in\{1,2\}$. By~\eqref{eq:relative-force}, \eqref{eq:passage-exit-domain}, $\widetilde m_j\le M$ and $\|X_j\|\ge h^2/20$ for $(X_j,\dot X_j)\in S$,
		\begin{equation}\label{eq:stopped-passage-force}
			\|\ddot X_i+g(X_i)\|\le PM(1+\|Y_1-Y_2\|^{-2}).
		\end{equation}
		\begin{proofclaim}\label{cl:stopped-state}$|D|\,\|\dot X_i-\dot Y_i\|+\frac{\|X_i-Y_i\|}{1+|\log|D||+\max(s,0)/|D|}\le PM$.\end{proofclaim}
		\begin{claimproof}
			Since $\psi(0)=0$, $\dot\psi\ge h/32$ (proof of Claim~\ref{cl:passage-clearance}) and $-\pi\le\psi\le5\pi/4$ on $[s_{\rm in},s]$, define $R=\max(|s_{\rm in}|,|s|)\le40\pi/h$ and $d=|D|<1$. By Claim~\ref{cl:passage-clearance} and~\eqref{eq:stopped-passage-force},
			\[
			\|\ddot X_i(t)+g(X_i(t))\|\le PM\big(1+(d+|t|)^{-2}\big)\quad(s_{\rm in}\le t\le s).
			\]
			Apply~\eqref{eq:passage-variation} with $z=X_i$ and $a=s_{\rm in}$; there $\phi_{s-s_{\rm in}}\big((X_i,\dot X_i)(s_{\rm in})\big)=(Y_i,\dot Y_i)(s)$. By Claim~\ref{cl:flow-velocity} and~\eqref{eq:passage-flow} at $(x,v)=(X_i,\dot X_i)(t)\in S$, $s_{\rm in}\le t\le s$, $\|D_v\dot Y(\tau)\|\le P$ and $\|D_vY(\tau)\|\le P|\tau|$ for $|\tau|\le2R$. With~\eqref{eq:force-moments},
			\begin{subequations}\label{eq:stopped-state-moments}
				\begin{equation}
					d\|\dot X_i-\dot Y_i\|\le PMd(2R+2/d)\le PM.
				\end{equation}
				For the positions, $\log(1+R/d)\le\log(1+R)+|\log d|$ yields
				\begin{equation}
					\begin{aligned}
						\|X_i-Y_i\|&\le PM\big(2R^2+2\log(1+R/d)+2\max(s,0)/d\big)\\
						&\le PM\big(1+|\log d|+\max(s,0)/d\big).
					\end{aligned}\qedhere
				\end{equation}
			\end{subequations}
		\end{claimproof}
		By Claim~\ref{cl:stopped-state} for $i=1,2$ and $\|Y_1-Y_2\|\ge P^{-1}\min\{1,|D|+|s|\}$ from Claim~\ref{cl:passage-clearance}, using $\max(s,0)/(|D|+|s|)\le1$ for $|s|\le1$, $|s|\le P$ for $|s|\ge1$, and~\eqref{eq:passage-entry},
		\begin{equation}\label{eq:strict-passage-tracking}
			\frac{\|(X_1-X_2)-(Y_1-Y_2)\|}{\|Y_1-Y_2\|}
			\le PM(1+|\log|D||)/|D|\le PH^{-2}<1/2 .
		\end{equation}
		Together with Claim~\ref{cl:stopped-state}, \eqref{eq:strict-passage-tracking} gives~\eqref{eq:passage-state} on $[s_{\rm in},s_+)$.
		
		By Claim~\ref{cl:stopped-state}, $\|(X_i,\dot X_i)-(Y_i,\dot Y_i)\|\le PM/|D|\le PH^{-2}<2^{-27}h^6$. By continuity, the same bound holds at $s=s_+$  if the solution exists there. On $[s_{\rm in},s_+)$, Claim~\ref{cl:passage-clearance}, \eqref{eq:passage-state} and $\|X_i\|\ge h^2/20$ for $(X_i,\dot X_i)\in S$ give
		\begin{equation}\label{eq:strict-passage-clearance}
			\min\{\|X_1\|,\|X_2\|,\|X_1-X_2\|\}\ge\min\{h^2/20,\min(1,|D|)/(2P)\}>0.
		\end{equation}
		Claim~\ref{cl:collision-continuation} and~\eqref{eq:strict-passage-clearance} show that the solution $(X_1,X_2)$ exists on an open interval containing $s_+$. At $s_+$, the bound $\|(X_i,\dot X_i)-(Y_i,\dot Y_i)\|<2^{-27}h^6$ and Lemma~\ref{lm:state-segment}, applied with $z=(Y_i,\dot Y_i)(s_+)$, which satisfies~\eqref{eq:segment-entry} by Claim~\ref{cl:orb-elements}, give
		\begin{equation}\label{eq:passage-endpoint-interior}
			(X_i,\dot X_i)(s_+)\in\{z:\|z-(Y_i,\dot Y_i)(s_+)\|<2^{-27}h^6\}\subset S\quad(i=1,2).
		\end{equation}
		By~\eqref{eq:strict-passage-tracking}, \eqref{eq:passage-endpoint-interior} and continuity, $s_+\in J$ and~\eqref{eq:passage-state} holds on $[s_{\rm in},s_+]$. Choose $\eta>0$ with $[s_+,s_++\eta]\subset J$. Then~\eqref{eq:passage-stopping-sup} gives
		\begin{equation}\label{eq:passage-endpoint-time}
			s_+\ge\min\{s_++\eta,\psi^{-1}(5\pi/4)\}\ \Longrightarrow\ s_+=\psi^{-1}(5\pi/4).
		\end{equation}
		\begin{proofclaim}\label{cl:next-opposition}$\exists!\,s_{\rm out}\in(\psi^{-1}(3\pi/4),\psi^{-1}(5\pi/4)):\ \psi_X(s_{\rm out})=\pi$.\end{proofclaim}
		\begin{claimproof}
			At $s_{\rm in}$, $X_i=Y_i$ and $\psi_X=\psi$. By~\eqref{eq:passage-state}, Claim~\ref{cl:lifted-chord} applies to $(x,y)=(X_i,Y_i)$ for $i=1,2$ and gives
			\begin{equation}\label{eq:opposition-angle-error}
				|\psi_X(s)-\psi(s)|\le\pi\sum_{i=1}^2\frac{\|X_i(s)-Y_i(s)\|}{\|Y_i(s)\|}\le PH^{-2}<\pi/8 .
			\end{equation}
			On $[s_{\rm in},s_+]$,~\eqref{eq:segment-outer} gives $|X_i\times\dot X_i|\ge h/8$. The functions $X_i\times\dot X_i$ are continuous, do not vanish, and equal $L_i$ at $s_{\rm in}$. Since $L_1>0>L_2$, $X_1\times\dot X_1>0>X_2\times\dot X_2$ and
			\begin{equation}\label{eq:actual-opposition-unique}
				\dot\psi_X=\frac{X_1\times\dot X_1}{\|X_1\|^2}-\frac{X_2\times\dot X_2}{\|X_2\|^2}
				\ge\frac h8(\|X_1\|^{-2}+\|X_2\|^{-2})>0 .
			\end{equation}
			By~\eqref{eq:opposition-angle-error}, $\psi_X(\psi^{-1}(3\pi/4))\le7\pi/8<\pi<9\pi/8\le\psi_X(\psi^{-1}(5\pi/4))$. Continuity gives existence and~\eqref{eq:actual-opposition-unique} gives uniqueness on $[s_{\rm in},s_+]$, so this point is the minimum $s_{\rm out}$ defined before~\eqref{eq:mutual-force-integral}.
		\end{claimproof}
		By~\eqref{eq:central-window}, $\psi([-h^5,h^5])\subset(-\pi/4,\pi/4)$. Claim~\ref{cl:next-opposition} and $\dot\psi>0$ give $[-h^5,h^5]\subset[s_{\rm in},s_{\rm out}]$. Lemma~\ref{lm:state-segment} and~\eqref{eq:invariant-bounds} give $\|D^2f\|\le P$ on the segment from $(Y_i,\dot Y_i)(s)$ to $(X_i,\dot X_i)(s)$.
		For $|s|\le h^5$, define \mbox{$C(s)=Dn(v)+sU$} and $Y=Y_1-Y_2$. Claim~\ref{cl:passage-chord} and~\eqref{eq:passage-state} give
		\begin{equation}\label{eq:central-chord-comparisons}
			\|Y-C(s)\|\le\min\{Ps^2(|D|+|s|),\,\|C(s)\|/2\},\quad
			\|X_1-X_2-Y\|\le\|Y\|/2 .
		\end{equation}
		Apply~\eqref{eq:gravity-difference} to $(x,y)=(Y,X_1-X_2)$ and to $(x,y)=(C(s),Y)$, with $\|Y\|\ge\|C(s)\|/2\ge(|D|+|s|)/P$ from~\eqref{eq:central-chord-comparisons}, Claim~\ref{cl:passage-line} and~\eqref{eq:passage-transverse}. By Claim~\ref{cl:passage-integral}, $\int_0^\infty (|D|+s)^{-3}\,ds=1/(2D^2)$ and 
		\[
		\int_0^\infty s(|D|+s)^{-3}\,ds=1/(2|D|).
		\]
		The first application, Claim~\ref{cl:stopped-state} and these two integrals give
		\begin{subequations}\label{eq:passage-force}
			\begin{equation}
				\begin{aligned}
					\int_{-h^5}^{h^5}\|g(X_1-X_2)-g(Y_1-Y_2)\|\,ds
					&\le PM\int_{-h^5}^{h^5}\frac{1+|\log|D||+\max(s,0)/|D|}{(|D|+|s|)^3}\,ds\\
					&\le PM(1+|\log|D||)/D^2.
				\end{aligned}
			\end{equation}
			The second application and~\eqref{eq:central-chord-comparisons} give
			\begin{equation}
				\int_{-h^5}^{h^5}\|g(Y_1-Y_2)-g(D\,n(v)+sU)\|\,ds\le P\int_{-h^5}^{h^5}\frac{s^2}{(|D|+|s|)^2}\,ds\le P.
			\end{equation}
			Finally, by~\eqref{eq:passage-log-integral} and Claim~\ref{cl:passage-integral},
			\begin{equation}
				\int_{-h^5}^{h^5}\frac{P(|s|+M/|D|)}{(|D|+|s|)^2}\,ds\le P(1+|\log|D||+M/D^2).
			\end{equation}
		\end{subequations}
		For $|s|\le h^5$, the bounds $\|D^2 f\|\le P$, $\|\dot Y_i\|\le\sqrt{20}/h$, $\|\ddot Y_i\|=\|Y_i\|^{-2}\le100/h^4$, and~\eqref{eq:passage-state} give
		\begin{equation*}
			\|\nabla_v f(X_i(s),\dot X_i(s))-\nabla_v f(Y_i(s),\dot Y_i(s))\|\le PM/|D|.
		\end{equation*}
		Also,
		\begin{equation*}
			\|\nabla_v f(Y_i(s),\dot Y_i(s))-\nabla_v f(Y_i(0),\dot Y_i(0))\|\le P|s|.
		\end{equation*}
		Since $\psi_X(s_{\rm out})-\psi_X(s_{\rm in})=2\pi$, \eqref{eq:actual-opposition-unique} gives $s_{\rm out}-s_{\rm in}\le2\pi/\inf\dot\psi_X\le P$. For $s\in[s_{\rm in},s_{\rm out}]$ with $|s|>h^5$, Claim~\ref{cl:passage-clearance} and~\eqref{eq:passage-state} give $\|g(X_1-X_2)\|\le P$. Also $\|g(X_i)\|\le(20/h^2)^2$ by~\eqref{eq:segment-outer}. Claim~\ref{cl:passage-line} and~\eqref{eq:passage-transverse} give
		\[
		\int_{|s|>h^5}\|g(D\,n(v)+sU)\|\,ds\le2P\int_{h^5}^\infty s^{-2}\,ds=2P/h^5\le P .
		\]
		On $|s|\le h^5$ replace $\nabla_vf(X_i,\dot X_i)$ by $\nabla_vf(Y_i(0),\dot Y_i(0))$ and $g(X_1-X_2)$ by $g(Dn(v)+sU)$; the errors are bounded by~\eqref{eq:passage-force} and the two bounds on $\nabla_vf$ after it. On $|s|>h^5$ use $\|\nabla_vf\|\le P$ from~\eqref{eq:invariant-bounds}, $s_{\rm out}-s_{\rm in}\le P$, $\|g(X_1-X_2)\|\le P$ and the preceding display. By Claim~\ref{cl:linear-impulse}, this gives~\eqref{eq:mutual-force-integral}:
		\begin{equation*}\begin{aligned}
				&\left|\int_{s_{\rm in}}^{s_{\rm out}}\nabla_v f(X_i,\dot X_i)\cdot g(X_1-X_2)\,ds
				-\frac{2\nabla_v f(Y_i(0),\dot Y_i(0))\cdot n_\perp}{D\|n_\perp\|^2\|U\|}\right|\\
				&\quad\le P(1+|\log|D||+M/D^2)+PM(1+|\log|D||)/D^2+P\\
				&\quad\le P(1+|\log|D||)(1+M/D^2).
		\end{aligned}\end{equation*}
		Differentiating~\eqref{eq:invariant-bounds} at $t=0$ gives $\nabla_x f(x,v)\cdot v-\nabla_v f(x,v)\cdot g(x)=0$. Thus, for $(x,v)=(X_i,\dot X_i)$,
		\[
		\frac{d}{ds}f(X_i,\dot X_i)
		=\nabla_v f(X_i,\dot X_i)\cdot(\ddot X_i+g(X_i)).
		\]
		By $\|\nabla_vf\|\le P$ from~\eqref{eq:invariant-bounds}, $\|g(X_j)\|\le(20/h^2)^2$, $\widetilde m_1+\widetilde m_2=M$ and $s_{\rm out}-s_{\rm in}\le P$,
		\begin{equation}\label{eq:central-field-contribution}
			\left|\int_{s_{\rm in}}^{s_{\rm out}}\nabla_v f(X_i,\dot X_i)\cdot\sum_{j=1}^2\widetilde m_jg(X_j)\,ds\right|
			\le(s_{\rm out}-s_{\rm in})P M(20/h^2)^2\le PM .
		\end{equation}
		By~\eqref{eq:relative-force}, $f(X_i,\dot X_i)(s_{\rm out})-f(X_i,\dot X_i)(s_{\rm in})$ equals $(-1)^i\widetilde m_{3-i}\int_{s_{\rm in}}^{s_{\rm out}}\nabla_vf(X_i,\dot X_i)\cdot g(X_1-X_2)\,ds$ minus the integral in~\eqref{eq:central-field-contribution}. Hence, by~\eqref{eq:mutual-force-integral}, the left side of~\eqref{eq:orb-impulse} for $i=1$, or of the bound for body~2 for $i=2$, is at most
		\[
		PM+P\widetilde m_{3-i}(1+|\log|D||)(1+M/D^2)
		\le P(1+|\log|D||)(M+M^2/D^2).
		\]
		This proves~\eqref{eq:orb-impulse} and the bound for body~2.
	\end{proof}
	
	\section[Proof of Lemma~\ref*{cl:orb-phase}]{Proof of Lemma~\ref{cl:orb-phase}}\label{app:cumulative}
	Subsections~\ref{app:accumulation}, \ref{app:between-cuts}, \ref{app:energy}, and~\ref{app:prograde-phase} prove Lemmas~\ref{cl:orb-prefix}, \ref{lm:between-cuts}, \ref{cl:orb-work}, and~\ref{cl:orb-phase}, respectively.
	\subsection[Proof of Lemma~\ref*{cl:orb-prefix}]{Proof of Lemma~\ref{cl:orb-prefix}}\label{app:accumulation}
	Fix a closed formula $\Phi$ with its grid and the data $\widetilde m_i$, $\widetilde x_i(0)$, $\dot{\widetilde x}_i(0)$ of Appendix~\ref{app:launch}. Throughout this appendix, $n=n(\Phi)$ and $m=T_{\rm len}(\Phi)$.
	Compute $B=2\ell_{4m+1}$ by $T_{\rm pair}(I_{\rm grid},4m+1)$. By Claim~\ref{cl:return-clock}, for $1\le i\le4m+1$,
	\begin{equation*}
		|k_i|\le(1+3\cdot2^{-21n})\gamma<2^{2b}.
	\end{equation*}
	By Definition~\ref{def:grid} and $b=\lceil\log_2\alpha\rceil$,
	\begin{equation*}
		\gamma<\alpha\le2^b.
	\end{equation*}
	For $j\in\mathbb Z$ let $k(j)$ be the unique element of $[-H,H]\cap\mathbb Z$ with $2k(j)\equiv j\bmod (2H+1)$. Define
	\[
	\mathcal S=\{(2H+1)\ell_i+2k_i:1\le i\le4m+1\}.
	\]
	Let $X=(X_1,X_2)$ and $y=(y_1,y_2)$. For $z\in\{X,y\}$ let $\psi_z=\arg z_1-\arg z_2$ be chosen continuous in $t$ with $\psi_z(0)\in[-2\pi,0)$. Take $\operatorname{dom}\psi_y=\mathbb R$. Consider the condition
	\[
	X_1\times\dot X_1>0>X_2\times\dot X_2 .
	\]
	Let $\operatorname{dom}\psi_X$ be the maximal interval $[0,T)$ on which the solution $(X_1,X_2)$ of~\eqref{eq:relative-force} exists, has $X_1,X_2,X_1-X_2\ne0$, and satisfies this condition. For $z\in\{X,y\}$ and $t\in\operatorname{dom}\psi_z$,
	\[
	\dot\psi_z=(z_1\times\dot z_1)/\|z_1\|^2-(z_2\times\dot z_2)/\|z_2\|^2>0.
	\]
	For $j\in\mathbb Z$ and $z\in\{X,y\}$ define
	\[
	I_j(z)=\{t\in\operatorname{dom}\psi_z:(2j-1)\pi\le\psi_z(t)\le(2j+1)\pi\}.
	\]
	For integers $i<j$, the definition of $I_i(z),I_j(z)$ gives
	\begin{equation}\label{eq:passage-overlap}
		I_i(z)\cap I_j(z)=
		\begin{cases}
			\{t\in\operatorname{dom}\psi_z:\psi_z(t)=(2i+1)\pi\},&j=i+1,\\
			\varnothing,&j\ge i+2 .
		\end{cases}
	\end{equation}
	The set $\{t\in\operatorname{dom}\psi_z:\psi_z(t)=(2i+1)\pi\}$ has at most one element since $\dot\psi_z>0$. For $[a,b]\subseteq\operatorname{dom}\psi_z$,
	\[
	I_j(z)\cap[a,b]\ne\varnothing
	\ \Longrightarrow\ (\psi_z(a)-\pi)/(2\pi)\le j\le(\psi_z(b)+\pi)/(2\pi).
	\]
	In particular the number of such $j$ is at most $2+(\psi_z(b)-\psi_z(a))/(2\pi)$.
	For integers $j\ge0$ let
	\[
	a_j=\inf\{t\in\operatorname{dom}\psi_X:\psi_X(t)=(2j-1)\pi\},
	\]
	with $\inf\varnothing=+\infty$. For $0\le j<(2H+1)B+1$ with $a_j,a_{j+1}<\infty$, $I_j(X)=[a_j,a_{j+1}]$.
	For finite $a_j$, let $z_i$ solve $\ddot z_i=-g(z_i)$ from $(z_i,\dot z_i)(a_j)=(X_i,\dot X_i)(a_j)$, $i=1,2$. On their common interval of existence define, when the set is nonempty,
	\begin{equation}\label{eq:conjunction-first-time}
		\tau_j=\min\left\{t>a_j:\frac{z_1(t)}{\|z_1(t)\|}=\frac{z_2(t)}{\|z_2(t)\|}\right\}.
	\end{equation}
	Since $\psi_X(a_j)=(2j-1)\pi$,
	\[
	\left\|\frac{z_1(a_j)}{\|z_1(a_j)\|}-\frac{z_2(a_j)}{\|z_2(a_j)\|}\right\|=2.
	\]
	If $z_1(t)/\|z_1(t)\|=z_2(t)/\|z_2(t)\|$ for some $t>a_j$, the set of such times in $[a_j,t]$ is closed and does not contain $a_j$, so the minimum in~\eqref{eq:conjunction-first-time} exists:
	\[
	\tau_j=\min\{s\in[a_j,t]:\|z_2(s)\|z_1(s)=\|z_1(s)\|z_2(s)\}\in(a_j,t].
	\]
	Set $Y_i(s)=z_i(\tau_j+s)$ and $D_j=\|Y_1(0)\|-\|Y_2(0)\|$ as in~\eqref{eq:passage-data}. If $(X_i,\dot X_i)(a_j)$, $i=1,2$, satisfy~\eqref{eq:segment-entry}, then $\tau_j$ is defined: $z_i$ exists on $\mathbb R$ with $\|z_i\|\le4$ by Lemma~\ref{cl:elliptic-complete}, and $(d/dt)(\arg z_1-\arg z_2)=\sum_i|z_i\times\dot z_i|/\|z_i\|^2\ge h/32$ since $z_1\times\dot z_1>0>z_2\times\dot z_2$ at $a_j\in\operatorname{dom}\psi_X$.
	For $y_1,y_2$ and $j=(2H+1)\ell+2k(j)$, the unique time with $\varphi_1-\varphi_2=2\pi j$, computed in the paragraph containing~\eqref{eq:conjunction-two-clocks}, is
	\[
	\tau_j^0=1+2\pi(H\ell+k(j))+M_1(v_{k(j)}).
	\]
	For $i\in\{1,2\}$ and $u\in\R$, let $\boldsymbol v_i^0(u)=\dot y_i(\varphi_i^{-1}(u))$ be the velocity of $y_i$ when $\arg y_i=u$. Since $\varphi_i(\tau_j^0)\in v_{k(j)}+2\pi\mathbb Z$ by~\eqref{eq:conjunction-two-clocks} and $\boldsymbol v_i^0$ is $2\pi$-periodic,
	\[
	\boldsymbol v_i^0(v_{k(j)})=\dot y_i(\tau_j^0).
	\]
	Fix an integer $0\le q\le(2H+1)B+1$ with $a_q<\infty$. Assume for every integer $0\le j<q$ that
	\begin{equation}\label{eq:prefix-hypothesis}
		\begin{aligned}
			|D_j|&\ge
			\begin{cases}
				W\xi 2^{-12n-1},&j\in\mathcal S,\\
				W/2,&j\notin\mathcal S,\ v_{k(j)}\in\mathcal N,\ |k(j)|\le 2^{2b},\\
				2^{-20}Wk(j)^2,&j\notin\mathcal S,\ v_{k(j)}\in\mathcal N,\ |k(j)|>2^{2b},\\
				dh^4/5000,&j\notin\mathcal S,\ v_{k(j)}\notin\mathcal N.
			\end{cases}
		\end{aligned}
	\end{equation}
	For each $k\in[-H,H]\cap\mathbb Z$,
	\begin{equation}\label{eq:offset-count}
		\#\{j\in[-1,(2H+1)B+1]\cap\mathbb Z:k(j)=k\}\le1+\lfloor((2H+1)B+2)/(2H+1)\rfloor=B+1 .
	\end{equation}
	For $0\le j\le (2H+1)B+1$, $\ell=(j-2k(j))/(2H+1)\in(-1,B+1]$. For $t=1,2$, summing~\eqref{eq:prefix-hypothesis} over $0\le j<q$ gives
	\begin{equation}\label{eq:prefix-gap-sum}
		\sum_{j=0}^{q-1}|D_j|^{-t}
		\le (B+1)\left[(2^{2b+1}+1)\left(\frac{2^{12n+1}}{W\xi}\right)^t
		+2(2^{20}/W)^t\sum_{k\ge1}k^{-2t}+(2H+1)(PH)^t\right]\le PH^{3t}.
	\end{equation}
	For $t=1,2$, $\sum_{k\ge1}k^{-2t}\le1+\int_1^\infty x^{-2t}\,dx\le2$. By~\eqref{eq:offset-count}, the three terms bound the contributions of $|k(j)|\le2^{2b}$, of $|k(j)|>2^{2b}$ with $v_{k(j)}\in\mathcal N$, and of $v_{k(j)}\notin\mathcal N$, respectively. The final inequality uses $W^{-1}\le18H^3h^2$, $d^{-1}\le4H$ and $t+1\le3t$. 
	Let $\mathcal U_q=\{j\in\mathbb Z:0\le j<q,\ j\notin\mathcal S,\ v_{k(j)}\in\mathcal N\}$.
	\begin{claim}\label{cl:sum-inner-gaps}$\displaystyle\sum_{j\in\mathcal U_q}(1+|k(j)|)W/|D_j|\le2^{5b+6}(1+\log H)$.\end{claim}
	\begin{claimproof}
		For $p=1,2$, $\sum_{k=1}^H k^{-p}\le1+\int_1^H x^{-p}\,dx$. Also $B<2\alpha\le2^{b+1}$ gives $B+1\le2^{b+1}$. Grouping the terms by the value of $k(j)$ and using~\eqref{eq:prefix-hypothesis} and~\eqref{eq:offset-count},
		\begin{equation}
			\begin{aligned}
				\sum_{j\in\mathcal U_q}\frac{(1+|k(j)|)W}{|D_j|}
				&\le (B+1)\left[2(2^{2b+1}+1)(1+2^{2b})+2^{21}\sum_{k=1}^H(k^{-2}+k^{-1})\right]\\
				&\le 2^{b+1}\left[2^{4b+4}+2^{21}(3+\log H)\right]\\
				&\le 2^{b+1}\,2^{4b+5}(1+\log H)\quad(b\ge6).\quad\text{\qedhere}
			\end{aligned}
		\end{equation}
	\end{claimproof}
	
	For $i\in\{1,2\}$ and a function $J(x,v)$, define
	\[
	\delta J(t)=J(X_i(t),\dot X_i(t))-J(y_i(t),\dot y_i(t)).
	\]
	
	Let $(x_i^\circ,v_i^\circ)$ be the unrounded state of body $i$ at time zero defined in Appendix~\ref{app:launch}. Define
	\[
	E_i^0=\mathcal E_1(y_i(0),\dot y_i(0))=
	\begin{cases}
		-1/2,&i=1,\\
		-(1+H^{-1})^{2/3}/2,&i=2
	\end{cases}
	\]
	by Claim~\ref{cl:kepler-rates}. For the modified orbit, with $R=R(\pi/2)$, $R'=R'(\pi/2)$ and $(w_1,w_2)=\boldsymbol w$, \eqref{eq:retrograde-ray-velocity} gives $\|\boldsymbol w(R,R')\|^2/2-1/R=E_2^0$. Since $\mathcal E_1$ is constant along solutions of $\ddot x=-g(x)$, $\mathcal E_1(x_i^\circ,v_i^\circ)=E_i^0$.
	\par Since $(x_1^\circ,v_1^\circ)=(y_1(0),\dot y_1(0))$, $x_1^\circ\times v_1^\circ=h$. For the modified orbit, constancy of $x\times\dot x$ and Claims~\ref{cl:radial-perturbation} and~\ref{cl:launch-velocity} give
	\[
	x_2^\circ\times v_2^\circ=-R\,w_1(R,R')=-(h^{-2}+d)^{-1/2}+O(PH^{-2}).
	\]
	Thus, $|x_i^\circ\times v_i^\circ|=(1+o(1))h$. By~\eqref{eq:unit-conic} with $\|e_{\rm vec}\|<1$, every point $x$ of the orbit through $(x_i^\circ,v_i^\circ)$ has $\|x\|\ge(x_i^\circ\times v_i^\circ)^2/2$. Hence,
	\begin{equation*}
		\|x_i^\circ\|\ge(x_i^\circ\times v_i^\circ)^2/2\ge h^2/4.
	\end{equation*}
	Since $E_i^0<0$ and $\|x_i^\circ\|\ge h^2/4$,
	\begin{equation*}
		\|v_i^\circ\|^2=2E_i^0+2/\|x_i^\circ\|\le8/h^2 .
	\end{equation*}
	By~\eqref{eq:round-launch-coordinate} applied to both coordinates,
	\begin{equation*}
		\max(\|X_i(0)-x_i^\circ\|,\|\dot X_i(0)-v_i^\circ\|)\le\sqrt2 H^{-6}.
	\end{equation*}
	The reverse triangle inequality gives
	\begin{equation*}
		\|X_i(0)\|\ge h^2/4-\sqrt2 H^{-6}\ge h^2/8.
	\end{equation*}
	By~\eqref{eq:kepler-specific-energy},
	\begin{equation}\label{eq:rounded-launch-energy}
		\begin{aligned}
			|\mathcal E_1(X_i(0),\dot X_i(0))-E_i^0|
			&\le \tfrac12\big(\|\dot X_i(0)\|+\|v_i^\circ\|\big)\|\dot X_i(0)-v_i^\circ\|
			+\frac{\|X_i(0)-x_i^\circ\|}{\|X_i(0)\|\,\|x_i^\circ\|}\\
			&\le\sqrt2 H^{-6}\big(\sqrt8/h+H^{-6}+32h^{-4}\big)\le PH^{-6}.
		\end{aligned}
	\end{equation}
	\begin{claim}\label{cl:launch-longitude}$h/4\le\psi_y(0)+2\pi\le8h$.\end{claim}
	\begin{claimproof}
		For $y_i$, $i=1,2$, let $u\in[-\pi,\pi]$ be the value of $u$ in~\eqref{eq:kepler-state} when $\arg y_i=\pi/2$. There $\|y_i\|=a_i(1-e_i\cos u)=h^2$ and $a_i\ge1/2$, so $1-e_i\cos u=h^2/a_i\le2h^2$.
		Since $\cos u>0$, both $1-e_i$ and $1-\cos u$ are at most $2h^2$.
		\par Thus, $2u^2/\pi^2\le1-\cos u\le2h^2\ \Longrightarrow\ |u|\le\pi h$.
		Hence $|u-e_i\sin u|\le(1-e_i)|u|+|u|^3/6\le(2\pi+\pi^3/6)h^3$.
		Let $\mathcal M_i(t)=u-e_i\sin u$ along $y_i$, with $u$ continuous in $t$. By~\eqref{eq:kepler-parameter-rate}, $\dot{\mathcal M}_1=1$ and $\dot{\mathcal M}_2=-(1+H^{-1})$. By~\eqref{eq:reference-paths}, $\arg y_1=\pi/2$ at $t=1$ and $\arg y_2=\pi/2$ at $t=1-2\pi/(3(H+1))$. Hence
		\begin{equation*}
			\mathcal M_1(0)-\mathcal M_1(1)=-1.
		\end{equation*}
		Also,
		\begin{equation*}
			\mathcal M_2(0)-\mathcal M_2(1-2\pi/(3(H+1)))=(1+H^{-1})\left(1-\frac{2\pi}{3(H+1)}\right)=1+\frac{1-2\pi/3}{H}.
		\end{equation*}
		At $t=0$ let $u_i,f_i\in[-\pi,\pi]$ be the values of $u$ and of $f$ from~\eqref{eq:kepler-lift} for $y_i$. Since $h^2/2\le (L_i^0)^2\le h^2$ and $1/2\le a_i\le1$, we have $h^2/2\le1-e_i^2\le2h^2$. Hence,
		\begin{subequations}\label{eq:prefix-start}
			\begin{equation}
				0.9\le|u_i-e_i\sin u_i|\le1.1.
			\end{equation}
			Since $u\mapsto u-e_i\sin u$ is odd and increasing, with values $\pi/2-e_i$ at $\pi/2$ and $5\pi/6-e_i/2$ at $5\pi/6$,
			\begin{equation}
				\pi/2-e_i<0.9<1.1<5\pi/6-e_i/2
				\ \Longrightarrow\ \pi/2<|u_i|<5\pi/6.
			\end{equation}
			By~\eqref{eq:kepler-state} and $x=\|x\|(p,p^\perp)n(f)$,
			\begin{equation}
				|\sin f_i|=\frac{\sqrt{1-e_i^2}\,|\sin u_i|}{1-e_i\cos u_i}\in[h/(4\sqrt2),\sqrt2\,h].
			\end{equation}
			Also,
			\begin{equation}
				\cos f_i=(\cos u_i-e_i)/(1-e_i\cos u_i)<0 .
			\end{equation}
		\end{subequations}
		Since $\mathcal M_1(0)<0<\mathcal M_2(0)$, we have $u_1<0<u_2$, so $f_1\in(-\pi,-\pi/2)$ and $f_2\in(\pi/2,\pi)$ by~\eqref{eq:prefix-start}. Hence $\pi+f_1=\arcsin|\sin f_1|$ and $\pi-f_2=\arcsin|\sin f_2|$. For $0\le z\le1$, $z\le\arcsin z\le\pi z/2$.
		By the formulas for $h^2/r_1(v)$ and $1/r_2(v)$ in Appendix~\ref{app:kepler}, $\arg y_1(0)=f_1$ and $\arg y_2(0)=f_2-\arctan(dh^2/\sqrt{1-h^2})$ modulo $2\pi$, and $0\le\arctan(dh^2/\sqrt{1-h^2})\le h$. By~\eqref{eq:prefix-start},
		\[
		\psi_y(0)+2\pi=(\pi+f_1)+(\pi-f_2)+\arctan(dh^2/\sqrt{1-h^2})\in[h/(2\sqrt2),(\pi\sqrt2+1)h]\subseteq[h/4,8h].\qedhere
		\]
	\end{claimproof}
	
	\begin{claim}\label{cl:initial-state}$\max_{i=1,2}\big(\|X_i(0)-y_i(0)\|+\|\dot X_i(0)-\dot y_i(0)\|\big)\le PH^{-2}$.\end{claim}
	\begin{claimproof}
		For body~1, $(x_1^\circ,v_1^\circ)=(y_1(0),\dot y_1(0))$, so rounding changes each vector by at most $\sqrt2H^{-6}$. For body~2, evaluate $R,r_2,R',r_2'$ at $\pi/2$.
		Claims~\ref{cl:radial-perturbation} and~\ref{cl:launch-velocity} give
		\begin{equation*}
			\|(0,R)-y_2(1-2\pi/(3(H+1)))\|=|R-r_2|\le PH^{-3}.
		\end{equation*}
		Also, since $\dot y_2(1-2\pi/(3(H+1)))=\boldsymbol w(r_2,r_2')$ by the sentences following~\eqref{eq:retrograde-ray-velocity},
		\begin{equation*}
			\|\boldsymbol w(R,R')-\dot y_2(1-2\pi/(3(H+1)))\|\le Ch^{-3}\|(R-r_2,R'-r_2')\|\le PH^{-2}.
		\end{equation*}
		The state of $y_2$ at time $1-2\pi/(3(H+1))$ satisfies~\eqref{eq:segment-entry} by the values of $a_2,e_2,L_2^0$ in Appendix~\ref{app:kepler}, and by Lemma~\ref{lm:state-segment} every point of the segment from it to the state $((0,R),\boldsymbol w(R,R'))$ of the modified orbit satisfies~\eqref{eq:segment-outer}.
		The map $\phi_{2\pi/(3(H+1))-1}$ sends these two states to $(y_2(0),\dot y_2(0))$ and $(x_2^\circ,v_2^\circ)$. Integrating its derivative along the segment, with Claim~\ref{cl:flow-velocity} and~\eqref{eq:passage-flow}, and adding the rounding error $\sqrt2H^{-6}$ of each vector gives
		\begin{equation}
			\max_{i=1,2}\big(\|X_i(0)-y_i(0)\|+\|\dot X_i(0)-\dot y_i(0)\|\big)
			\le P(H^{-3}+H^{-2})+2\sqrt2H^{-6}\le PH^{-2}.\qedhere
		\end{equation}
	\end{claimproof}
	By~\eqref{eq:angular-chord} and Claim~\ref{cl:initial-state}, $\min_{k\in\mathbb Z}|\psi_X(0)-\psi_y(0)-2\pi k|\le PH^{-2}=o(h)$. Since $\psi_X(0),\psi_y(0)\in[-2\pi,0)$, Claim~\ref{cl:launch-longitude} gives $k=0$ and $\psi_X(0)+2\pi\asymp h$. Moreover $\psi_y=\varphi_1-\varphi_2$: since $M_i(\pi/2)=0$, $M_i(v+2\pi)=M_i(v)+2\pi$ and $r_1\le8h^2/7$ on $[\pi/2,\pi/2+8h]$ by Claim~\ref{cl:arc-radius}, \eqref{eq:reference-clocks} gives $M_1(-3\pi/2+8h)\le-2\pi+8(8/7)^2h^4<-1<0$ and $0<1+(1-2\pi/3)/H<2\pi=M_2(5\pi/2)$, so $\varphi_1(0)\in(-3\pi/2+8h,\pi/2)$ and $\varphi_2(0)\in(\pi/2,5\pi/2)$ by~\eqref{eq:reference-paths}; the constant $\varphi_1-\varphi_2-\psi_y\in2\pi\mathbb Z$ then lies in $(-2\pi,2\pi)$ by Claim~\ref{cl:launch-longitude}.
	\begin{claim}\label{cl:first-opposition}$\max\{a_0,\sup_{0\le t\le a_0}(\|X_1-X_2\|^{-1}+\max_{i=1,2}(\|X_i\|^{-1}+\|\dot X_i\|))\}\le P,\quad a_0>0$.\end{claim}
	\begin{claimproof}
		Let $t_+$ be the unique time with $\psi_y(t_+)=-3\pi/4$. Since $\|y_i\|<2$ by~\eqref{eq:reference-radius-speed},
		\[
		\dot\psi_y=\sum_{i=1}^2 |L_i^0|/\|y_i\|^2\ge(|L_1^0|+|L_2^0|)/4=(1+o(1))h/2\ge h/4.
		\] Claim~\ref{cl:launch-longitude} gives $0<t_+\le8\pi/h$. For $0\le t\le t_+$,
		\[
		\min_{j\in\mathbb Z}|\psi_y(t)-2\pi j|
		\ge\min\{\psi_y(0)+2\pi,\,3\pi/4\}\ge ch .
		\]
		Each $(y_i,\dot y_i)$ satisfies~\eqref{eq:segment-entry}, so $\|y_i\|\ge h^2/10$, and~\eqref{eq:normalized-distance} gives $\|y_1-y_2\|\ge(h^2/5)\sin(ch/2)\ge ch^3/(5\pi)$.
		\par As long as $(X_i,\dot X_i)$, $i=1,2$, satisfy~\eqref{eq:segment-outer} and $\|X_1-X_2\|>ch^3/(10\pi)$, equation~\eqref{eq:relative-force} gives 
		\[
		\|\ddot X_i+g(X_i)\|\le PM.
		\]
		Apply~\eqref{eq:passage-variation} with $z=X_i$ and $a=0$, and compare $\phi_t(X_i(0),\dot X_i(0))$ with $\phi_t(y_i(0),\dot y_i(0))=(y_i(t),\dot y_i(t))$ by integrating $D\phi_t$ along the segment between the two initial states, which satisfies~\eqref{eq:segment-outer} by Lemma~\ref{lm:state-segment}. By Claim~\ref{cl:initial-state}, Claim~\ref{cl:flow-velocity} and~\eqref{eq:passage-flow}, 
		\begin{equation}\label{eq:first-opposition-tracking}
			\|(X_i(t),\dot X_i(t))-(y_i(t),\dot y_i(t))\|
			\le P H^{-2}+t P M\le P(H^{-2}+M)=o(h^3).
		\end{equation}
		Let $0\le t\le t_+$ be such that these two conditions hold on $[0,t)$. Then~\eqref{eq:first-opposition-tracking} gives, at time $t$,
		\begin{subequations}\label{eq:first-cut-clearance}
			\begin{equation}
				\|X_1-X_2\|\ge ch^3/(5\pi)-2P(H^{-2}+M)>ch^3/(10\pi).
			\end{equation}
			By~\eqref{eq:unit-conic}, $\|y_i\|\ge a_i(1-e_i)$, and $a_i(1-e_i)=(1+o(1))h^2/2$ by the values of $a_i,e_i$ in Appendix~\ref{app:kepler}. Thus,
			\begin{equation}
				\min_{i=1,2}\|X_i\|\ge h^2/10-P(H^{-2}+M)>h^2/20 .
			\end{equation}
		\end{subequations}
		Let $(a,e,L)$ be the quantities of~\eqref{eq:segment-entry} for $(X_i,\dot X_i)$ at this time. By~\eqref{eq:first-opposition-tracking} and Lemma~\ref{lm:state-segment}, $|a-a_i|+|e-e_i|+|L-L_i^0|\le PH^{-2}$. With the values of $a_i,e_i,L_i^0$ from Appendix~\ref{app:kepler},
		\begin{equation}\label{eq:first-cut-element-margins}
			\left(a,\frac{|L|}{h},\frac{2(1-e)}{h^2}\right)
			=\left(a_i,\frac{|L_i^0|}{h},\frac{2(1-e_i)}{h^2}\right)+O(PH^{-2}/h^2)
			=(1,1,1)+o(1).
		\end{equation}
		Thus, $a(1-e)/h^2\to1/2$, $e\to1$ with $e<1$, and all four inequalities in~\eqref{eq:segment-outer} are strict. Hence the two conditions cannot first fail at any $t\le t_+$, and by Claim~\ref{cl:collision-continuation} and~\eqref{eq:first-cut-clearance} the solution exists on $[0,t_+]$. By Claim~\ref{cl:lifted-chord} applied to $(X_i,y_i)$, $i=1,2$, on $[0,t_+]$ and~\eqref{eq:first-opposition-tracking},
		\begin{equation}\label{eq:first-opposition-crossing}
			\psi_X(0)<-\pi<-3\pi/4-P(H^{-2}+M)\le\psi_X(t_+),\quad \dot\psi_X>0.
		\end{equation}
		Hence, $0<a_0<t_+\le8\pi/h$. Equation~\eqref{eq:first-opposition-tracking} gives $\|\dot X_i\|\le\sqrt{20}/h+P(H^{-2}+M)\le P$.
	\end{claimproof}
	For $i=1,2$ and $0\le t\le a_0$, define $(x,v)=(X_i(t),\dot X_i(t))$. Claim~\ref{cl:first-opposition} gives $\|v\|+\|x\|\le P$, since $\|x\|\le\|X_i(0)\|+a_0\sup\|\dot X_i\|$. By~\eqref{eq:relative-force}, $\|\ddot X_i+g(X_i)\|\le PM$. For any $C^1$ real function $J$ defined near these states with $J(\phi_\tau(x,v))=J(x,v)$ for all $\tau$, let $J(t)=J(X_i(t),\dot X_i(t))$. Since $D_xJ\,v-D_vJ\,g(x)=0$,
	\begin{equation}\label{eq:launch-invariant}
		\sup_{0\le t\le a_0}|J(t)-J(0)|\le a_0\sup_{[0,a_0]}\|D_vJ\|\sup_{[0,a_0]}\|\ddot X_i+g(X_i)\|\le PM\sup_{[0,a_0]}\|D_vJ\|.
	\end{equation}
	For $J=\mathcal E_1,L,(e_{\rm vec})_1,(e_{\rm vec})_2$, the last supremum is $\le P$. Indeed $D_v\mathcal E_1[w]=v\cdot w$, $D_vL[w]=x\times w$ and $D_ve_{\rm vec}[w]=-(x\times w)v^\perp-Lw^\perp$ for $w\in\mathbb R^2$.
	
	For a solution of $\ddot x=-g(x)$ with $L=x\times\dot x\ne0$, $x/\|x\|=n(u)$ implies $e_{\rm vec}=-L\dot x^\perp-n(u)$. Thus, $\dot x=(n(u)+e_{\rm vec})^\perp/L$ whenever $\arg x=u$. Let $e_{{\rm vec},i}^0$ denote $e_{\rm vec}$ for $y_i$.
	\begin{claim}\label{cl:reference-velocity}$\sup_{u\in\mathbb R}\|\boldsymbol v_1^0(u)+\boldsymbol v_2^0(u)\|\le3dh$.\end{claim}
	\begin{claimproof}
		For $e=\sqrt{1-h^2}$ comparing~\eqref{eq:unit-conic} with the formulas for $h^2/r_1(v)$ and $1/r_2(v)$ in Appendix~\ref{app:kepler} gives
		\begin{equation*}
			(L_1^0,e_{{\rm vec},1}^0)=(h,(e,0)).
		\end{equation*}
		Also,
		\begin{equation*}
			(L_2^0,e_{{\rm vec},2}^0)=\bigl(-h/\sqrt{1+dh^2},(e,-dh^2)/(1+dh^2)\bigr).
		\end{equation*}
		Hence, at every $u\in\mathbb R$,
		\begin{equation}
			\begin{aligned}
				\|\boldsymbol v_1^0(u)+\boldsymbol v_2^0(u)\|
				&\le 2\left|\frac1{L_1^0}+\frac1{L_2^0}\right|
				+\frac{\|e_{{\rm vec},2}^0-e_{{\rm vec},1}^0\|}{|L_2^0|}\\
				&=\frac{2dh}{1+\sqrt{1+dh^2}}+\frac{dh\sqrt{1+e^2}}{\sqrt{1+dh^2}}\le3dh .\quad\text{\qedhere}
			\end{aligned}
		\end{equation}
	\end{claimproof}
	For $i\in\{1,2\}$ let $Y_i$ solve $\ddot Y_i=-g(Y_i)$, with $L=Y_i\times\dot Y_i$ and $e_{\rm vec}$ satisfying $|L-L_i^0|+\|e_{\rm vec}-e_{{\rm vec},i}^0\|\le PH^{-2}$, and let $v=\arg Y_i(0)$.
	\begin{claim}\label{cl:incident-velocity}$\|\dot Y_i(0)-\boldsymbol v_i^0(u)\|\le P(H^{-2}+|u-v|)\quad(u\in\mathbb R)$.\end{claim}
	\begin{claimproof}
		Apply $\dot x=(n(u)+e_{\rm vec})^\perp/L$ to $Y_i$ at $\arg Y_i=v$ and to $y_i$ at $\arg y_i=u$, with $\|n(u)-n(v)\|=2|\sin((u-v)/2)|\le|u-v|$ and $|L_i^0|\asymp h$.
		\begin{equation}
			\begin{aligned}
				\|\dot Y_i(0)-\boldsymbol v_i^0(u)\|
				&\le\frac{\|e_{\rm vec}-e_{{\rm vec},i}^0\|}{|L|}
				+\frac{2|L-L_i^0|}{|LL_i^0|}
				+\frac{|v-u|}{|L_i^0|}\\
				&\le P(H^{-2}+|v-u|).\quad\text{\qedhere}
			\end{aligned}
		\end{equation}
	\end{claimproof}
	Let $j$ be such that $a_j,a_{j+1}<\infty$ and the hypotheses of Lemma~\ref{cl:orb-passage} hold for $Y_1,Y_2$ defined after~\eqref{eq:conjunction-first-time}. Take $a\in\{a_j,a_{j+1}\}$ and $t$ between $a$ and $\tau_j$. Fix $i\in\{1,2\}$ and $\kappa>0$. For $s\in[a_j,a_{j+1}]$ let $\mathcal E_\kappa(s)=\mathcal E_\kappa(X_i(s),\dot X_i(s))$. Equation~\eqref{eq:relative-force}, Claim~\ref{cl:passage-clearance} and~\eqref{eq:passage-state} give
	\begin{equation}\label{eq:local-force}
		\|\ddot X_i(t)+\kappa g(X_i(t))\|\le P\big(|\kappa-1-\widetilde m_i|+\widetilde m_{3-i}(1+(|D_j|+|t-\tau_j|)^{-2})\big).
	\end{equation}
	\begin{claim}\label{cl:half-energy}$|\mathcal E_\kappa(t)-\mathcal E_\kappa(a)|\le P\big(|\kappa-1-\widetilde m_i|+\widetilde m_{3-i}(1+(|D_j|+|t-\tau_j|)^{-1})\big)$.\end{claim}
	\begin{claimproof}
		By~\eqref{eq:kepler-specific-energy}, $\dot{\mathcal E}_\kappa=\dot X_i\cdot(\ddot X_i+\kappa g(X_i))$. Lemma~\ref{cl:orb-passage} gives $\sup\|\dot X_i\|+|a-\tau_j|\le P$. Integrating $\dot{\mathcal E}_\kappa$ from $a$ to $t$ with~\eqref{eq:local-force} gives
		\begin{equation}\label{eq:half-passage-energy}
			\begin{aligned}
				|\mathcal E_\kappa(t)-\mathcal E_\kappa(a)|
				&\le P|\kappa-1-\widetilde m_i|
				+P\widetilde m_{3-i}\left(1+\int_{|t-\tau_j|}^{|a-\tau_j|}\frac{du}{(|D_j|+u)^2}\right)\\
				&\le P|\kappa-1-\widetilde m_i|+P\widetilde m_{3-i}\left(1+\frac1{|D_j|+|t-\tau_j|}\right).\quad\text{\qedhere}
			\end{aligned}
		\end{equation}
	\end{claimproof}
	Fix $i\in\{1,2\}$ and a state $(x,v)$ with $\mathcal E_1(x,v)<0$ and $x\times v\ne0$. For $J\in\{\mathcal E_1,L,(e_{\rm vec})_1,(e_{\rm vec})_2\}$ define $\delta J=J(x,v)-J(y_i(0),\dot y_i(0))$.
	\begin{technicallemma}\label{lm:prefix-conic}
		If $\max_J|\delta J|\le H^{-3/2}$, then $(x,v)$ satisfies~\eqref{eq:segment-entry}, $(x\times v)L_i^0>0$, and $\rho(\cdot)=\rho(\cdot\,;x,v)$ satisfies $\sup_{\varphi\in\mathbb R}|\rho(\varphi)-r_i(\varphi)|\le P\max_J|\delta J|$.
	\end{technicallemma}
	\begin{proof}
		The values $L_1^0=h$, $L_2^0=-(h^{-2}+d)^{-1/2}$ and $E_i^0$, together with the bounds on $\delta J$, give
		\begin{subequations}\label{eq:prefix-conic-element-margins}
			\begin{equation}
				(\mathcal E_1,L/L_i^0)=(-1/2+O(P/H),1+O(H^{-3/2}/h)).
			\end{equation}
			Therefore
			\begin{equation}
				(a,L^2/h^2)=\big(-1/(2\mathcal E_1),(L/L_i^0)^2(L_i^0/h)^2\big)=(1,1)+o(1).
			\end{equation}
			By~\eqref{eq:kepler-vector},
			\begin{equation}
				e^2=1+2\mathcal E_1L^2=1-(1+o(1))h^2<1.
			\end{equation}
			Also,
			\begin{equation}
				a(1-e)=L^2/(1+e)=(1+o(1))h^2/2.
			\end{equation}
		\end{subequations} Equation~\eqref{eq:prefix-conic-element-margins} gives~\eqref{eq:segment-entry} and $LL_i^0>0$.
		\par For every $\varphi\in\mathbb R$, $1+e_{\rm vec}\cdot n(\varphi)\ge1-e\ge h^2/20$ for $e_{\rm vec}$ and for $e_{{\rm vec},i}^0$. Subtracting~\eqref{eq:unit-conic} for the two orbits gives
		\[
		|\rho(\varphi)-r_i(\varphi)|
		\le \frac{20|L+L_i^0|\,|\delta L|}{h^2}
		+\frac{400|L_i^0|^2\|e_{\rm vec}-e_{{\rm vec},i}^0\|}{h^4}
		\le P\max_J|\delta J|.\qedhere
		\]
	\end{proof}
	\begin{technicallemma}\label{cl:orb-prefix}
		Let $q\in\mathbb Z$ satisfy $0\le q\le(2H+1)B+1$, $a_q<\infty$ and~\eqref{eq:prefix-hypothesis} for $0\le j<q$. Then $a_q\le PBH$. For $i=1,2$,
		\begin{equation}\label{eq:prefix-state}
			\sup_{0\le t\le a_q}\big(\|X_i(t)-y_i(t)\|+\|\dot X_i(t)-\dot y_i(t)\|\big)\le PH^{-2}.
		\end{equation}
		For each $i=1,2$, define $\delta\mathcal E_1(t)=\mathcal E_1(X_i(t),\dot X_i(t))-E_i^0$. Then
		\begin{equation}\label{eq:prefix-energy-sum}
			\sum_{j=0}^{q-1}|\delta\mathcal E_1(a_{j+1})-\delta\mathcal E_1(a_j)|\le PH^{-3}.
		\end{equation}
		The time $\tau_q$ is defined, and $(Y_i(0),\dot Y_i(0))=(z_i,\dot z_i)(\tau_q)$, $i=1,2$, satisfy~\eqref{eq:segment-entry}, $L_1>0>L_2$ and $|D_q|\le P/H$. Let $v$ be the value of $\arg Y_1(0)$ nearest $v_{k(q)}$. For $i=1,2$,
		\begin{equation}\label{eq:conjunction-comparison}
			\begin{aligned}
				|\tau_q-\tau_q^0|+|v-v_{k(q)}|
				&+\|Y_i(0)-y_i(\tau_q^0)\|+\|\dot Y_i(0)-\dot y_i(\tau_q^0)\|\le PH^{-2}.
			\end{aligned}
		\end{equation}
	\end{technicallemma}
	\begin{proof}
		For each $i\in\{1,2\}$ and each $J\in\{\mathcal E_1,L,(e_{\rm vec})_1,(e_{\rm vec})_2\}$, let $J(t)=J(X_i(t),\dot X_i(t))$. Since $J(y_i(t),\dot y_i(t))$ is constant in $t$, $J(a_{j+1})-J(a_j)=\delta J(a_{j+1})-\delta J(a_j)$ for $0\le j<q$. For each $j$, let $D,U,n_\perp,v$ be defined by~\eqref{eq:passage-data} from the $Y_1,Y_2$ of $a_j$; thus $D=D_j$.
		\begin{proofclaim}\label{cl:prefix-element-bound}$\max_{0\le j\le q}|\delta J(a_j)|\le PH^{-2}$.\end{proofclaim}
		\begin{claimproof}
			Define
			\begin{equation}\label{eq:prefix-stop}
				q'=\min\bigl(\{q\}\cup\{j:0\le j\le q,\ \max_{i,J}|\delta J(a_j)|\ge H^{-3/2}\}\bigr).
			\end{equation}
			Claim~\ref{cl:initial-state}, Lemma~\ref{lm:state-segment} and~\eqref{eq:launch-invariant} give $|\delta J(0)|\le PH^{-2}$ and $|\delta J(a_0)|\le PH^{-2}+PM<H^{-3/2}$.
			At each $a_j$ with $j<q'$, Lemma~\ref{lm:prefix-conic} gives~\eqref{eq:segment-entry}, $L_1>0>L_2$, and $\sup_v|\rho_i(v)-r_i(v)|\le PH^{-3/2}$ where $\rho_i(v)$ is $\|z_i\|$ at $\arg z_i=v$ for the $z_i$ of~\eqref{eq:conjunction-first-time}. Equations~\eqref{eq:radial-difference}, \eqref{eq:prefix-hypothesis} and the bounds on $d$ and $W$ following~\eqref{eq:return-launch} give
			\[
			(PH^3)^{-1}\le|D_j|\le\sup_v|r_1(v)-r_2(v)|+PH^{-3/2}\le8d+PH^{-3/2}\le P/H .
			\]
			Hence Lemma~\ref{cl:orb-passage} applies on $[a_j,a_{j+1}]$ for every $j<q'$, with $s_{\rm in}=a_j-\tau_j$ and $s_{\rm out}=a_{j+1}-\tau_j$. Summing~\eqref{eq:orb-impulse} with $f=J$ over $j<q'$ and using~\eqref{eq:prefix-gap-sum} gives
			\begin{subequations}\label{eq:prefix-elements}
				\begin{equation}
					\begin{aligned}
						\sum_{j=0}^{q'-1}|J(a_{j+1})-J(a_j)|
						&\le PM\sum_{j=0}^{q'-1}|D_j|^{-1}
						+P(1+\log H)\left(q'M+M^2\sum_{j=0}^{q'-1}|D_j|^{-2}\right)\\
						&\le PH^{-2}+PH^{-4}\le PH^{-2}.
					\end{aligned}
				\end{equation}
				Telescoping the increments gives
				\begin{equation}
					\max_{0\le j\le q'}|\delta J(a_j)|\le|\delta J(0)|+PM+\sum_{j=0}^{q'-1}|J(a_{j+1})-J(a_j)|\le PH^{-2}<H^{-3/2}.
				\end{equation}
			\end{subequations}
			If $q'<q$, then~\eqref{eq:prefix-stop} and~\eqref{eq:prefix-elements} give $H^{-3/2}\le\max_{i,J}|\delta J(a_{q'})|\le PH^{-2}<H^{-3/2}$. Hence, $q'=q$.
		\end{claimproof}
		Fix $i\in\{1,2\}$. Since $\mathcal E_1(y_i(t),\dot y_i(t))=E_i^0$ for all $t$, $\delta\mathcal E_1(t)=\mathcal E_1(X_i(t),\dot X_i(t))-E_i^0$.
		\begin{proofclaim}\label{cl:prefix-energy}$\sum_{j=0}^{q-1}|\delta\mathcal E_1(a_{j+1})-\delta\mathcal E_1(a_j)|\le PH^{-3}$.\end{proofclaim}
		\begin{claimproof}
			For each $0\le j<q$, with $v=\arg Y_1(0)$ as in~\eqref{eq:passage-data}, Claims~\ref{cl:prefix-element-bound}, \ref{cl:incident-velocity} and~\ref{cl:reference-velocity} give
			\[
			2|\dot Y_i(0)\cdot n_\perp|
			=|(\dot Y_1(0)+\dot Y_2(0))\cdot n_\perp|
			\le P(d+H^{-2})\le P/H ,
			\]
			since $U\cdot n_\perp=0$ and $\|n_\perp\|\le1$. By~\eqref{eq:passage-transverse}, $\|n_\perp\|^{-1}\le8\|U\|/h\le P$. Apply~\eqref{eq:orb-impulse} with $f=\mathcal E_1$, for which $\nabla_v\mathcal E_1(x,v)=v$, and sum over $j$ using~\eqref{eq:prefix-gap-sum}.
			\begin{align}
				\sum_{j=0}^{q-1}|\delta\mathcal E_1(a_{j+1})-\delta\mathcal E_1(a_j)|
				&\le \frac{PM}{H}\sum_{j=0}^{q-1}|D_j|^{-1}
				+P(1+\log H)\left(qM+M^2\sum_{j=0}^{q-1}|D_j|^{-2}\right)\notag\\
				&\le PH^{-3}+PH^{-4}\le PH^{-3}.\qedhere
			\end{align}
		\end{claimproof}
		For $i\in\{1,2\}$ let $\mathcal M_X(t)$ and $\mathcal M_y(t)$ be the values of $\mathcal M=u-e\sin u$ at the states $(X_i(t),\dot X_i(t))$ and $(y_i(t),\dot y_i(t))$, with $u$ as in~\eqref{eq:kepler-state} chosen continuously in $t$ and the two values of $u$ at $t=0$ within $\pi$ of each other. Define
		\[
		\delta\mathcal M(t)=\mathcal M_X(t)-\mathcal M_y(t).
		\]
		\begin{proofclaim}\label{cl:prefix-energy-time}$\max\{H^3\max_{0\le j\le q}|\delta\mathcal E_1(a_j)|,\,a_q/(BH)\}\le P$.\end{proofclaim}
		\begin{claimproof}
			By~\eqref{eq:rounded-launch-energy}, \eqref{eq:launch-invariant}, and Claim~\ref{cl:prefix-energy},
			\[
			\max_{0\le j\le q}|\delta\mathcal E_1(a_j)|
			\le PH^{-6}+PM+\sum_{j=0}^{q-1}|\delta\mathcal E_1(a_{j+1})-\delta\mathcal E_1(a_j)|\le PH^{-3}.
			\]
			For $j<q$ and $t\in[a_j,a_{j+1}]$, $\|Y_i\|\le4$, $\|\dot Y_i\|\le\sqrt{20}/h$ and $|Y_i\times\dot Y_i|\ge h/4$ by~\eqref{eq:segment-entry}. Equations~\eqref{eq:passage-state} and~\eqref{eq:prefix-gap-sum} give $\|X_i(t)-Y_i(t-\tau_j)\|+\|\dot X_i(t)-\dot Y_i(t-\tau_j)\|\le PH^{-2}$. Thus, $\|X_i\|\le5$ and
			\[
			|X_i\times\dot X_i-Y_i\times\dot Y_i|
			\le\|X_i-Y_i\|\|\dot Y_i\|+\|X_i\|\|\dot X_i-\dot Y_i\|\le PH^{-2}<h/8 .
			\]
			Hence $X_1\times\dot X_1\ge h/8$ and $X_2\times\dot X_2\le-h/8$. Since $\|X_i\|\le5$, $\dot\psi_X=\sum_i|X_i\times\dot X_i|/\|X_i\|^2$ gives $\dot\psi_X\ge2(h/8)/25=h/100$. Integrating over $[a_0,a_q]$, where $\psi_X$ increases by $2\pi q$, and using $q\le(2H+1)B+1$ and $a_0\le P$ from Claim~\ref{cl:first-opposition},
			\begin{equation}\label{eq:cut-elapsed-time}
				a_q-a_0\le\frac{100}{h}\int_{a_0}^{a_q}\dot\psi_X\,dt
				=\frac{200\pi q}{h}\le PBH .\qedhere
			\end{equation}
		\end{claimproof}
		Fix $i\in\{1,2\}$ and $0\le t\le a_q$. On $[0,a_0]$, $\|\ddot X_i+g(X_i)\|\le PM$ and $a_0\le P$ by~\eqref{eq:relative-force} and Claim~\ref{cl:first-opposition}. On each $[a_j,a_{j+1}]$, $j<q$, integrate~\eqref{eq:local-force} with $\kappa=1$ over $[a_j,\tau_j]$ and over $[\tau_j,a_{j+1}]$. Equation~\eqref{eq:prefix-gap-sum} yields
		\begin{equation}\label{eq:prefix-force}
			\int_0^{a_q}\|\ddot X_i(t)+g(X_i(t))\|\,dt\le PM\left(1+\sum_{j=0}^{q-1}(1+|D_j|^{-1})\right)\le PH^{-2}.
		\end{equation}
		By Claim~\ref{cl:half-energy} with $\kappa=1$, for $a\in\{a_j,a_{j+1}\}$,
		\begin{equation}\label{eq:prefix-anomaly}
			\int_{\min(a,\tau_j)}^{\max(a,\tau_j)}|\delta\mathcal E_1(t)-\delta\mathcal E_1(a)|\,dt
			\le PM\left(|a-\tau_j|+\log(1+|a-\tau_j|/|D_j|)\right)\le PM(1+\log H).
		\end{equation}
		\begin{proofclaim}\label{cl:state-and-anomaly}$|\delta\mathcal M(t)|+\|X_i(t)-y_i(t)\|+\|\dot X_i(t)-\dot y_i(t)\|\le PH^{-2}\quad(0\le t\le a_q)$.\end{proofclaim}
		\begin{claimproof}
			At $t=0$, Claim~\ref{cl:initial-state} and Lemma~\ref{lm:state-segment} give $|\delta\mathcal M(0)|\le PH^{-2}$. Along $(X_i,\dot X_i)$, equation~\eqref{eq:kepler-anomaly-rate} and the chain rule give
			\[
			\dot{\mathcal M}=\operatorname{sgn}(L)(-2(E_i^0+\delta\mathcal E_1(t)))^{3/2}+\nabla_v\mathcal M\cdot(\ddot X_i+g(X_i)).
			\]
			For $-1\le E\le-1/4$, $|(d/dE)(-2E)^{3/2}|\le3\sqrt2$. The next bound uses~\eqref{eq:rounded-launch-energy} and~\eqref{eq:launch-invariant} on $[0,a_0]$, Claim~\ref{cl:prefix-energy-time} for $|\delta\mathcal E_1(a_j)|$, and~\eqref{eq:prefix-anomaly} on $[a_j,\tau_j]$ and $[\tau_j,a_{j+1}]$. For $t\in[a_j,a_{j+1}]$, $\int_{a_j}^{t}|\delta\mathcal E_1(s)|\,ds\le\int_{a_j}^{a_{j+1}}|\delta\mathcal E_1(s)|\,ds$.
			\begin{subequations}\label{eq:prefix-integrated-anomaly}
				\begin{equation}
					\int_0^t|\delta\mathcal E_1(s)|\,ds
					\le Pa_0(H^{-6}+M)+Pa_qH^{-3}+2qPM(1+\log H).
				\end{equation}
				Subtracting $\dot{\mathcal M}_y=\operatorname{sgn}(L_i^0)(-2E_i^0)^{3/2}$ from $\dot{\mathcal M}$ and integrating gives
				\begin{equation}
					|\delta\mathcal M(t)|
					\le|\delta\mathcal M(0)|+3\sqrt2\int_0^t|\delta\mathcal E_1(s)|\,ds
					+\sup\|\nabla_v\mathcal M\|\int_0^t\|\ddot X_i(s)+g(X_i(s))\|\,ds .
				\end{equation}
			\end{subequations}
			Claim~\ref{cl:prefix-element-bound} and~\eqref{eq:passage-state} give $\max_J|\delta J(t)|\le PH^{-2}+PM/|D_j|\le PH^{-2}$ on each $[a_j,a_{j+1}]$, $j<q$.  The same bound holds on $[0,a_0]$ by Claim~\ref{cl:initial-state}, Lemma~\ref{lm:state-segment} and~\eqref{eq:launch-invariant}. By Lemma~\ref{lm:prefix-conic} and Claim~\ref{cl:element-derivatives}, $\sup\|\nabla_v\mathcal M\|\le P$. Insert this,~\eqref{eq:prefix-force}, $a_0\le P$, $a_q\le PBH$ and $q\le(B+1)(2H+1)$ in~\eqref{eq:prefix-integrated-anomaly}.
			Thus,
			\begin{equation*}
				|\delta\mathcal M(t)|\le PH^{-2}+P(BH)H^{-3}+PM(B+1)(2H+1)(1+\log H)\le PH^{-2}.
			\end{equation*}
			Let $a$ and $a^0$ be the semimajor axes at $(X_i,\dot X_i)$ and at $(y_i,\dot y_i)$. Since $\mathcal E_1=-1/(2a)$,
			\begin{equation*}
				|\delta a|=2aa^0|\delta\mathcal E_1|.
			\end{equation*}
			The reverse triangle inequality and $e=\|e_{\rm vec}\|$ give
			\begin{equation*}
				e\|\delta(e_{\rm vec}/e)\|\le\|\delta e_{\rm vec}\|+|\delta e|\le2\|\delta e_{\rm vec}\|.
			\end{equation*}
			Apply Claim~\ref{cl:elements-to-state} to the states $(y_i,\dot y_i)(t)$ and $(X_i,\dot X_i)(t)$ with $d=h^2/80$.
			\begin{equation*}
				\|X_i-y_i\|+\|\dot X_i-\dot y_i\|\le P\big(|\delta\mathcal M|+\max_J|\delta J(t)|\big)\le PH^{-2}.\qedhere
			\end{equation*}
		\end{claimproof}
		At $a_q$, Claim~\ref{cl:prefix-element-bound} gives $\max_J|\delta J(a_q)|\le PH^{-2}<H^{-3/2}$. Lemma~\ref{lm:prefix-conic} gives~\eqref{eq:segment-entry} and $L_1>0>L_2$. With $v=\arg Y_1(0)$ for the $Y_i$ defined from $a_q$, \eqref{eq:radial-difference} gives
		\[
		|D_q|\le\sum_{i=1}^2|\rho_i(v)-r_i(v)|+|r_1(v)-r_2(v)|
		\le PH^{-2}+8d\le P/H .
		\]
		For these $Y_i$, $(d/ds)(\arg Y_1-\arg Y_2)=\sum_i|L_i|/\|Y_i\|^2\ge1/P$ by~\eqref{eq:segment-entry}, and $\arg Y_1-\arg Y_2$ increases by $\pi$ from $s=a_q-\tau_q$ to $s=0$, so $\tau_q-a_q\le\pi P$. Fix $a_q\le t\le\tau_q$.
		By Lemma~\ref{lm:state-segment}, the segment from $(y_i,\dot y_i)(a_q)$ to $(X_i,\dot X_i)(a_q)=(Y_i,\dot Y_i)(a_q-\tau_q)$ satisfies~\eqref{eq:segment-outer}. Integrating $D\phi_{t-a_q}$ along it, with Claim~\ref{cl:flow-velocity}, \eqref{eq:passage-flow} and Claim~\ref{cl:state-and-anomaly} at $a_q$, gives
		\[
		\begin{aligned}
			&\|Y_i(t-\tau_q)-y_i(t)\|+\|\dot Y_i(t-\tau_q)-\dot y_i(t)\|\\
			&\quad\le P\big(\|X_i(a_q)-y_i(a_q)\|+\|\dot X_i(a_q)-\dot y_i(a_q)\|\big)\le PH^{-2}.
		\end{aligned}
		\]
		At $a_q$, $Y_i(a_q-\tau_q)=X_i(a_q)$ and $\psi_X(a_q)=(2q-1)\pi$, so the continuous choice of $\arg Y_1-\arg Y_2$ starting from this value equals $2\pi q$ at $s=0$. By Claim~\ref{cl:lifted-chord} applied to $(X_i,y_i)$ on $[0,a_q]$ and to $(Y_i(\cdot-\tau_q),y_i)$ on $[a_q,\tau_q]$,
		\[
		|\psi_y(\tau_q)-2\pi q|\le\pi\sum_{i=1}^2\frac{\|Y_i(0)-y_i(\tau_q)\|}{\|y_i(\tau_q)\|}\le PH^{-2}.
		\]
		By the definition of $\tau_q^0$ and $\psi_y=\varphi_1-\varphi_2$, $\psi_y(\tau_q^0)=2\pi q$.
		Choose the value $v$ of $\arg Y_1(0)$ modulo $2\pi$ nearest to $v_{k(q)}$. Then
		\begin{subequations}\label{eq:prefix-conjunction-transport}
			\begin{equation}
				|\tau_q-\tau_q^0|\le|\psi_y(\tau_q)-2\pi q|/\inf\dot\psi_y\le PH^{-2}.
			\end{equation}
			Since $\arg y_1(\tau_q^0)\equiv v_{k(q)}\pmod{2\pi}$ and $|(\arg y_1)'|\le P$,~\eqref{eq:angular-chord} gives
			\begin{equation}
				|v-v_{k(q)}|\le P\|Y_1(0)-y_1(\tau_q)\|
				+\sup|(\arg y_1)'|\,|\tau_q-\tau_q^0|\le PH^{-2}.
			\end{equation}
			Since $\|\dot y_i\|+\|\ddot y_i\|\le P$ by~\eqref{eq:reference-radius-speed}, the bound on $Y_i(t-\tau_q)-y_i(t)$ at $t=\tau_q$ gives
			\begin{equation}
				\|Y_i(0)-y_i(\tau_q^0)\|+\|\dot Y_i(0)-\dot y_i(\tau_q^0)\|
				\le PH^{-2}+P|\tau_q-\tau_q^0|\le PH^{-2}\quad(i=1,2).
			\end{equation}
		\end{subequations}
		Equation~\eqref{eq:prefix-conjunction-transport} proves~\eqref{eq:conjunction-comparison}. Claims~\ref{cl:prefix-energy}, \ref{cl:prefix-energy-time} and~\ref{cl:state-and-anomaly} give~\eqref{eq:prefix-energy-sum}, the bound $a_q\le PBH$ and~\eqref{eq:prefix-state}, respectively.
	\end{proof}
	\subsection[Proof of Lemma~\ref*{lm:between-cuts}]{Proof of Lemma~\ref{lm:between-cuts}}\label{app:between-cuts}
	For integers $j\ge0$ with $a_j<\infty$ and $\mathcal E_1(X_i(a_j),\dot X_i(a_j))<0$, $i=1,2$, and for $v\in\mathbb R$, let $D_*(v)|_{a_j}=\rho(v;X_1(a_j),\dot X_1(a_j))-\rho(v;X_2(a_j),\dot X_2(a_j))$.
	\begin{claim}\label{cl:first-ray-values}$\max_{\sigma=\pm1}\big|\left.D_*(\vartheta_\sigma)\right|_{a_0}-(r_1-R)(\vartheta_\sigma)\big|\le PH^{-4}$.\end{claim}
	\begin{claimproof}
		Fix $\sigma\in\{-1,1\}$ and $i\in\{1,2\}$. Let $J(x,v)=\rho(\vartheta_\sigma;x,v)$, which satisfies $J(\phi_\tau(x,v))=J(x,v)$ by~\eqref{eq:unit-conic}. By~\eqref{eq:prefix-state} at $q=0$, \eqref{eq:round-launch-coordinate} and Lemma~\ref{lm:state-segment}, the states $(X_i(t),\dot X_i(t))$, $0\le t\le a_0$, and the segment from $(x_i^\circ,v_i^\circ)$ to $(X_i(0),\dot X_i(0))$ satisfy~\eqref{eq:segment-outer}. Claim~\ref{cl:radius-differential} gives $\|DJ\|\le P$ there. By~\eqref{eq:launch-invariant},
		\begin{align}
			|J(X_i(a_0),\dot X_i(a_0))-J(x_i^\circ,v_i^\circ)|
			&\le |J(X_i(a_0),\dot X_i(a_0))-J(X_i(0),\dot X_i(0))|\notag\\
			&\quad+\sup\|DJ\|\,\|(X_i(0),\dot X_i(0))-(x_i^\circ,v_i^\circ)\|
			\le PM+2PH^{-6}.\label{eq:first-cut-radii}
		\end{align}
		By the definitions of $(x_i^\circ,v_i^\circ)$ and $r$, $J(x_1^\circ,v_1^\circ)=r_1(\vartheta_\sigma)$ and $J(x_2^\circ,v_2^\circ)=r(\vartheta_\sigma)$. By Claim~\ref{cl:orb-init} and~\eqref{eq:first-cut-radii} for $i=1,2$,
		\begin{equation}\label{eq:first-cut-ray-error}
			\left|\left.D_*(\vartheta_\sigma)\right|_{a_0}-(r_1-R)(\vartheta_\sigma)\right|
			\le2(PM+2PH^{-6})+|r(\vartheta_\sigma)-R(\vartheta_\sigma)|\le PH^{-4}.\qedhere
		\end{equation}
	\end{claimproof}
	For $q=(2H+1)\ell+2k(q)$ and $\sigma\in\{-1,1\}$, define, with $D_*=D_*|_{a_q}$,
	\begin{equation}\label{eq:normalized-rays}
		z^\sigma=\frac{(D_*-r_1+r_2)(\vartheta_\sigma)+W(\beta-\alpha\ell)}{W\xi}.
	\end{equation}
	The superscripts $-$ and $+$ denote $\sigma=-1$ and $\sigma=1$, respectively.
	For $v\in\mathbb R$ set
	\[
	\delta_jD_*(v)=D_*(v)|_{a_{j+1}}-D_*(v)|_{a_j}.
	\]
	For each $\sigma$, Claim~\ref{cl:radius-differential} with $k=0$ shows that $f(x,v)=\rho(\vartheta_\sigma;x,v)$ satisfies~\eqref{eq:invariant-bounds}. By the definition of $D_*$, $\delta_jD_*(\vartheta_\sigma)$ is the change of $f(X_1,\dot X_1)$ from $a_j$ to $a_{j+1}$ minus the change of $f(X_2,\dot X_2)$.
	
	For each integer $1\le i\le4m+1$, define $u_i=D_{(2H+1)\ell_i+2k_i}/(W\xi)$ whenever $a_{(2H+1)\ell_i+2k_i}<\infty$.
	
	For $u\in\mathbb R$ and $U\in\mathbb R^2$ with $n(u)\cdot U^\perp\ne0$, define
	\begin{equation}\label{eq:impulse-vector}
		\boldsymbol b(u,U)=\frac{U^\perp}{\|U\|\,(n(u)\cdot U^\perp)} .
	\end{equation}
	Equation~\eqref{eq:passage-data} gives $n_\perp=(n(v)\cdot U^\perp)U^\perp/\|U\|^2$, hence $n_\perp/(\|U\|\|n_\perp\|^2)=\boldsymbol b(v,U)$.
	Let $P\ge1$. For both $(z,V)=(v,U),(\widehat v,\widehat U)$ in $\mathbb R\times\mathbb R^2$, assume $P^{-1}\le|n(z)\cdot V^\perp|\le\|V\|\le P$.
	\begin{claim}\label{cl:impulse-continuity}$\|\boldsymbol b(\widehat v,\widehat U)-\boldsymbol b(v,U)\|\le2P^3(|\widehat v-v|+\|\widehat U-U\|)$.\end{claim}
	\begin{claimproof}
		Define $u=U^\perp/\|U\|$, $d=n(v)\cdot U^\perp$ and use hats at the second pair. Equation~\eqref{eq:normalized-distance} gives $\|\widehat u-u\|\le P\|\widehat U-U\|$. Since $\|n'\|=1$, $|\widehat d-d|\le P|\widehat v-v|+\|\widehat U-U\|$. Thus,
		\begin{equation}
			\|\widehat u/\widehat d-u/d\|\le P\|\widehat u-u\|+P^2|\widehat d-d|
			\le P^3|\widehat v-v|+2P^2\|\widehat U-U\|.\qedhere
		\end{equation}
	\end{claimproof}
	Fix $0\le j\le(2H+1)B$ with $a_j<\infty$ and~\eqref{eq:prefix-hypothesis} for all $0\le j'<j$. Let $v$ and $U$ be defined by~\eqref{eq:passage-data} for the $Y_1,Y_2$ of $a_j$, with $v$ chosen as in Lemma~\ref{cl:orb-prefix}.
	\begin{claim}\label{cl:kick-vector}$\|\boldsymbol b(v,U)-\boldsymbol b(v_{k(j)},2\boldsymbol v_1^0(v_{k(j)}))\|\le P/H$.\end{claim}
	\begin{claimproof}
		Lemma~\ref{cl:orb-prefix} and Claim~\ref{cl:reference-velocity} give
		\begin{equation}\label{eq:kick-velocity-error}
			\|U-2\boldsymbol v_1^0(v_{k(j)})\|
			\le\sum_{i=1}^2\|\dot Y_i(0)-\dot y_i(\tau_j^0)\|
			+\|\dot y_1(\tau_j^0)+\dot y_2(\tau_j^0)\|\le PH^{-2}+3dh\le P/H.
		\end{equation}
		By~\eqref{eq:passage-transverse}, $|n(v)\cdot U^\perp|\ge h/8$. For the pair $(v_{k(j)},2\boldsymbol v_1^0(v_{k(j)}))$, $|n(v_{k(j)})\cdot(2\boldsymbol v_1^0(v_{k(j)}))^\perp|=2h/r_1(v_{k(j)})\ge h$. By~\eqref{eq:reference-radius-speed} and~\eqref{eq:kick-velocity-error}, $\|2\boldsymbol v_1^0(v_{k(j)})\|$ and $\|U\|$ are at most $6/h+P/H$. By Claim~\ref{cl:impulse-continuity}, \eqref{eq:conjunction-comparison} and~\eqref{eq:kick-velocity-error},
		\[
		\|\boldsymbol b(v,U)-\boldsymbol b(v_{k(j)},2\boldsymbol v_1^0(v_{k(j)}))\|
		\le2P^3(PH^{-2}+P/H)\le 4P^4/H .\qedhere
		\]
	\end{claimproof}
	For $y_1$ at $\arg y_1=v$ the velocity is $w_rn(v)+w_\theta n'(v)$, where $w_r=\sqrt{1-h^2}\sin v/h$, $w_\theta=h/r_1(v)$ and $w=(w_r^2+w_\theta^2)^{1/2}$. Fix \mbox{$v,s,c\in\mathbb R$}. Let $\delta$ denote the derivative, with respect to the velocity at the fixed position $r_1(v)n(v)$ and in the direction $-2c\,\boldsymbol b(v,2\boldsymbol v_1^0(v))$, of quantities of the solution of $\ddot x=-g(x)$ through the state $(r_1(v)n(v),\boldsymbol v_1^0(v))$. By~\eqref{eq:impulse-vector}, the components of this direction in the basis $(n(v),n'(v))$ are
	\begin{equation}\label{eq:polar-velocity-variation}
		(\delta w_r,\delta w_\theta)=\frac{-2c\,(-2w_\theta,2w_r)}{(2w)(-2w_\theta)}
		=\frac{c}{w}(-1,w_r/w_\theta).
	\end{equation}
	Let $\delta r_1(v+s)$ be this derivative of $\rho(v+s;\cdot)$ and $\delta L$ this derivative of $x\times\dot x$. By~\eqref{eq:polar-velocity-variation},
	\[
	\delta L=r_1(v)\delta w_\theta=cr_1(v)^2w_r/(hw).
	\]
	Applying $\delta$ to~\eqref{eq:orb-binet} with $\kappa=1$ at $L=h$ gives
	\begin{subequations}\label{eq:ray-velocity-kick}
		\begin{equation}
			\frac{\delta r_1(v+s)}{r_1(v+s)^2}
			=\frac{2(1-\cos s)}{h^3}\delta L+
			\left(\frac{\delta w_r}{h}-\frac{w_r\,\delta L}{h^2}\right)\sin s.
		\end{equation}
		Substituting~\eqref{eq:polar-velocity-variation}, $\delta L$ and $w^2=w_r^2+h^2/r_1(v)^2$ gives
		\begin{equation}
			\delta r_1(v+s)=\frac{c\,r_1(v+s)^2r_1(v)^2}{h^3}
			\left(\frac{2w_r}{hw}(1-\cos s)-w\sin s\right).
		\end{equation}
	\end{subequations}
	Below, for a fixed $j$, $w_r,w_\theta,w$ without argument denote their values at $v=v_{k(j)}$.
	Fix an integer $1\le i\le4m+1$ and set $q=(2H+1)\ell_i+2k_i$. Assume $a_{q+1}<\infty$ and~\eqref{eq:prefix-hypothesis} holds for $0\le j\le q$.
	Fix $\sigma\in\{-1,1\}$ and let $v=\arg Y_1(0)$ for the $Y_1$ of $a_q$, chosen as in Lemma~\ref{cl:orb-prefix}.
	In the next claim, $\delta r_1$ is given by~\eqref{eq:ray-velocity-kick} with $v=v_{k_i}$ and $c=\widetilde m_2/D_q$.
	\begin{claim}\label{cl:kick-linear}$\delta r_1(\vartheta_\sigma)=-\widetilde m_2(\vartheta_\sigma-v_{k_i})r_1(v_{k_i})^4w/(h^3D_q)+O(PH^{-4})$.\end{claim}
	\begin{claimproof}
		Define $s=\vartheta_\sigma-v_{k_i}$. Claim~\ref{cl:grid-longitude} and~\eqref{eq:prefix-hypothesis} give $|s|\le P/H$ and $|c|\le PH^{-2}$. For any $u$, $r_1'(u)=r_1(u)^2\sqrt{1-h^2}\sin(u)/h^2$, so $|(r_1^2)'|\le16/h^2$ by~\eqref{eq:reference-radius-speed}. In~\eqref{eq:ray-velocity-kick} use $|1-\cos s|\le s^2/2$ and $|\sin s-s|\le |s|^3/6$:
		\begin{equation}
			\begin{aligned}
				&\left|\delta r_1(\vartheta_\sigma)+c\,s\,r_1(v_{k_i})^4w/h^3\right|\\
				&\le\frac{|c|r_1(v_{k_i})^2}{h^3}
				\left[r_1(\vartheta_\sigma)^2\left(\frac{|w_r|s^2}{hw}+\frac{w|s|^3}{6}\right)+\frac{16ws^2}{h^2}\right]
				\le P|c|s^2\le PH^{-4}.\quad\text{\qedhere}
			\end{aligned}
		\end{equation}
	\end{claimproof}
	At $\pi/2$, $(r_1,w_\theta,w)=(h^2,h^{-1},\sqrt{2-h^2}/h)$. Differentiate $w^2=2/r_1-1$. By~\eqref{eq:reference-radius-speed}, $r_1\le2$, $h/r_1\le w\le3/h$, and $|r_1'|\le4/h^2$. Thus,
	\begin{equation}\label{eq:radial-coefficient-slope}
		|(r_1^4w)'|=|r_1^2r_1'(4r_1w-1/w)|\le 4(4/h^2)(24/h+2/h)=416h^{-3} .
	\end{equation}
	By~\eqref{eq:radial-coefficient-slope} and Claim~\ref{cl:grid-longitude},
	\begin{equation}\label{eq:kick-coefficient}
		\left|r_1(v_{k_i})^4w/h^3-h^4\sqrt{2-h^2}\right|
		\le h^{-3}|v_{k_i}-\pi/2|\sup_{|u-\pi/2|\le1/8}|(r_1^4w)'(u)|\le P/H .
	\end{equation}
	Subtracting Claim~\ref{cl:grid-longitude} at $k=k_i$ from the same claim at $k=\sigma\gamma$, where $v_{\sigma\gamma}=\vartheta_\sigma$ and $|k_i|+\gamma\le P$, gives
	\begin{equation}\label{eq:kick-ray-angle}
		\vartheta_\sigma-v_{k_i}=-2\pi(\sigma\gamma-k_i)/((2H+1)h^3)+O(PH^{-2}).
	\end{equation}
	\begin{claim}\label{cl:orb-kick}$\delta_qD_*(\vartheta_\sigma)/(W\xi)=(1+\xi\omega/\alpha)(\sigma-k_i/\gamma)/(2u_i)+O(P/H)$.\end{claim}
	\begin{claimproof}
		For $j=1,2$ define $G_j=\nabla_w\rho(\vartheta_\sigma;Y_j(0),\allowbreak\dot Y_j(0))$. Define also $G_0=\nabla_w\rho(\vartheta_\sigma;y_1(\tau_q^0),\allowbreak\dot y_1(\tau_q^0))$. By Lemma~\ref{lm:state-segment}, Claim~\ref{cl:radius-differential} and~\eqref{eq:conjunction-comparison},
		\begin{subequations}\label{eq:kick-two-gradients}
			\begin{equation}
				\|G_1-G_0\|\le2^{95}h^{-24}\big(\|Y_1(0)-y_1(\tau_q^0)\|+\|\dot Y_1(0)-\dot y_1(\tau_q^0)\|\big)\le PH^{-2}.
			\end{equation}
			Since $\nabla_w\rho(\arg x;x,w)=\nabla_w\|x\|=0$, integrating $\partial_\varphi\nabla_w\rho$ from $\varphi=\arg x$ to $\varphi=\vartheta_\sigma$, for $x=Y_j(0)$ with $\arg x=v$ and for $x=y_1(\tau_q^0)$ with $\arg x\equiv v_{k_i}\pmod{2\pi}$, and using Claim~\ref{cl:radius-differential}, \eqref{eq:kick-ray-angle} and~\eqref{eq:conjunction-comparison}, gives
			\begin{equation}
				\max_{0\le j\le2}\|G_j\|\le2^{95}h^{-24}(|\vartheta_\sigma-v_{k_i}|+|v-v_{k_i}|)\le P/H.
			\end{equation}
		\end{subequations}
		Define $\boldsymbol b_1=\boldsymbol b(v,U)$ and $\boldsymbol b_0=\boldsymbol b(v_{k_i},2\boldsymbol v_1^0(v_{k_i}))$. By~\eqref{eq:passage-transverse} and Claim~\ref{cl:kick-vector}, $\|\boldsymbol b_1\|\le P$ and
		\[
		\|\boldsymbol b_1-\boldsymbol b_0\|\le P/H.
		\]
		Since $|D_q|^{-1}\le PH^3$ and $\mu/|D_q|\le PH^{-2}$,~\eqref{eq:kick-two-gradients} gives
		\begin{equation}\label{eq:kick-substitution-error}
			\begin{aligned}
				&\frac{2}{|D_q|}\left|(\widetilde m_2G_1+\widetilde m_1G_2)\cdot\boldsymbol b_1-\mu G_0\cdot\boldsymbol b_0\right|\\
				&\le\frac{2\mu}{|D_q|}\big(\|G_1-G_0\|\|\boldsymbol b_1\|+\|G_0\|\|\boldsymbol b_1-\boldsymbol b_0\|\big)
				+\frac{2\|\boldsymbol b_1\|}{|D_q|}(|\widetilde m_2-\mu|+\widetilde m_1)\max_{j=1,2}\|G_j\|\le PH^{-4}.
			\end{aligned}
		\end{equation}
		With $M\le PH^{-5}$ the right side of~\eqref{eq:orb-impulse} satisfies
		\begin{equation}\label{eq:selected-impulse-remainder}
			P(1+|\log|D_q||)(M+M^2/D_q^2)\le P(1+\log H)(H^{-5}+H^{-4})\le PH^{-4}.
		\end{equation}
		By~\eqref{eq:orb-impulse} for bodies $1$ and $2$ with $f=\rho(\vartheta_\sigma;\cdot)$ and $n_\perp/(\|U\|\|n_\perp\|^2)=\boldsymbol b_1$, $\delta_qD_*(\vartheta_\sigma)$ equals $-(2/D_q)(\widetilde m_2G_1+\widetilde m_1G_2)\cdot\boldsymbol b_1$ up to twice~\eqref{eq:selected-impulse-remainder}. By~\eqref{eq:kick-substitution-error} this is $-(2\mu/D_q)G_0\cdot\boldsymbol b_0+O(PH^{-4})$. By the definition of $\delta$, $-(2\mu/D_q)G_0\cdot\boldsymbol b_0$ is the $\delta r_1(\vartheta_\sigma)$ of~\eqref{eq:ray-velocity-kick} with $c=\mu/D_q$, that is, $\mu/\widetilde m_2\le2$ times the quantity in Claim~\ref{cl:kick-linear}. Substituting~\eqref{eq:kick-coefficient} and~\eqref{eq:kick-ray-angle} gives
		\begin{equation}\label{eq:kick-ray}
			\delta_qD_*(\vartheta_\sigma)=\frac{2\pi\mu h\sqrt{2-h^2}}{2H+1}\,\frac{\sigma\gamma-k_i}{D_q}+O(PH^{-4}).
		\end{equation}
		Divide~\eqref{eq:kick-ray} by $W\xi$ and use $D_q=W\xi u_i$. By the fourth, third and first equations in~\eqref{eq:return-launch},
		\begin{equation*}
			\frac{2\pi\mu h\sqrt{2-h^2}}{(2H+1) W^2\xi^2}
			=\frac{9(\alpha+\xi\omega)h^2\sqrt{2-h^2}}{2\xi^2}
			=\frac{1+\xi\omega/\alpha}{2\gamma}.
		\end{equation*}
		Hence
		\begin{equation*}
			\frac{\delta_qD_*(\vartheta_\sigma)}{W\xi}
			=(1+\xi\omega/\alpha)\frac{\sigma-k_i/\gamma}{2u_i}+O(P/H).\qedhere
		\end{equation*}
	\end{claimproof}
	
	For real $v$ define the $2\pi$-periodic function
	\[
	K(v)=\begin{cases}0,&v\in\mathcal N,\\
		2w_r(v)/w(v)-hw(v)\cot((\pi/2-v)/2),&v\notin\mathcal N.\end{cases}
	\]
	\begin{technicallemma}\label{lm:full-drift}
		$(\mu/d)\|K\|_\infty\le PH^{-4}$ and
		\[
		\left|\frac{\mu}{d}\sum_{k=-H}^H K(v_k)-W(\alpha+\xi\omega)\right|
		\le CW(\alpha+\xi\omega)h^2(1+|\log h|)+PH^{-4}.
		\]
	\end{technicallemma}
	\begin{proof}
		Let $(dM_i,d\Psi)=(M_i'(v),\Psi'(v))\,dv$. On the complement of $\mathcal N$, $|\sin((\pi/2-v)/2)|\ge\sin(1/16)$. Since $w\ge w_\theta=h/r_1\ge h/2$ and $w^2=2/r_1-1\le4/h^2$ by~\eqref{eq:reference-radius-speed}, and $|w_r|\le w$, $\|K\|_\infty\le2+2/\sin(1/16)$.
		The bounds $\mu\le2\alpha/(H^5h^3)$ and $d\ge1/(4H)$ following~\eqref{eq:return-launch} therefore give $(\mu/d)\|K\|_\infty\le PH^{-4}$.
		\begin{proofclaim}\label{cl:kernel-sampling}$\displaystyle\frac{\mu}{d}\sum_{k=-H}^HK(v_k)=\frac{\mu(2H+1)}{2\pi d}\int_0^{2\pi}K\,dM_1+O(PH^{-4})$.\end{proofclaim}
		\begin{claimproof}
			Define $J_k=\Psi^{-1}([\Psi(v_k),\Psi(v_k)+2\pi/(2H+1)])$, $-H\le k\le H$. Since 
			\[
			\Psi(v_k)=-2\pi(k+1/3)/(2H+1)
			\]
			and $\Psi(v+2\pi)=\Psi(v)+2\pi$, the intervals $J_k$, $-H\le k\le H$, have pairwise disjoint interiors and their union is an interval of length $2\pi$.
			Off $\overline{\mathcal N}$, $|w'|\le\|(w_r',w_\theta')\|=\sqrt{1-h^2}/h$ and
			\[
			|K'|\le4/(hw)+1/\sin(1/16)+hw/(2\sin^2(1/16))\le P .
			\]
			On $\mathcal N$, $K'=0$. Each of the two points of $\partial\mathcal N$ modulo $2\pi$ lies in at most two of the $J_k$, and $K$ jumps there by at most $2\|K\|_\infty$. Since $\int_{J_k}d\Psi=2\pi/(2H+1)$ and $\sup_{J_k}|K-K(v_k)|$ is at most $\int_{J_k}|K'|\,dv$ plus the jumps in $J_k$,
			\[
			\left|\sum_{k=-H}^{H}K(v_k)-\frac{2H+1}{2\pi}\int_0^{2\pi} K\,d\Psi\right|
			\le\sum_{k=-H}^H\sup_{v\in J_k}|K(v)-K(v_k)|\le2\pi P+8\|K\|_\infty .
			\]
			By~\eqref{eq:radial-difference}, $\|r_1-r_2\|_\infty\le8d$. By~\eqref{eq:reference-clocks} and $\sqrt{1+dh^2}-1=dh^2/(1+\sqrt{1+dh^2})$,
			\begin{equation}\label{eq:clock-measures}
				\begin{aligned}
					\|\Psi'-M_1'\|_\infty
					&\le h^{-1}\!\left(8d\|r_1+r_2\|_\infty+
					\|r_2\|_\infty^2\big((1+H^{-1})\sqrt{1+dh^2}-1\big)\right)\\
					&\le P(d+H^{-1})\le P/H .
				\end{aligned}
			\end{equation}
			By~\eqref{eq:clock-measures}, the difference between $\frac{\mu(2H+1)}{2\pi d}\int_0^{2\pi}K\,d\Psi$ and $\frac{\mu(2H+1)}{2\pi d}\int_0^{2\pi}K\,dM_1$ is bounded by
			\begin{equation}\label{eq:kernel-measure-bound}
				\frac{\mu(2H+1)}{2\pi d}\int_0^{2\pi}|K|\,|\Psi'-M_1'|\,dv
				\le\frac{\mu}{d}(2H+1)\|K\|_\infty\frac{P}{H}\le PH^{-4}.
			\end{equation}
			Multiplying the bound on $\big|\sum_{k}K(v_k)-\frac{2H+1}{2\pi}\int_0^{2\pi}K\,d\Psi\big|$ by $\mu/d$ also gives $PH^{-4}$, since $(\mu/d)(2\pi P+8\|K\|_\infty)\le PH^{-4}$.
		\end{claimproof}
		For $y_1$ let $u$ be as in~\eqref{eq:kepler-state} and let $dl=w\,dM_1$. Since $M_1(\varphi_1(t))=t-1$ and $w=\|\dot y_1\|$, $dl$ is the arclength element of $y_1$.
		Since $w_r(2\pi-v)=-w_r(v)$, $w(2\pi-v)=w(v)$ and $M_1'(2\pi-v)=M_1'(v)$, the substitution $v\mapsto2\pi-v$ gives
		\begin{equation}\label{eq:drift-odd-average}
			\int_0^{2\pi}\frac{w_r}{w}\,dM_1
			=-\int_0^{2\pi}\frac{w_r}{w}\,dM_1=0 .
		\end{equation}
		On $\mathcal N$, Claim~\ref{cl:arc-radius} gives $M_1'=r_1^2/h\le64h^3/49$. Hence, by~\eqref{eq:drift-odd-average} and $|w_r|\le w$,
		\begin{equation}\label{eq:kernel-excluded}
			\left|\int_{[0,2\pi]\setminus\mathcal N}(w_r/w)\,dM_1\right|
			\le\int_{\pi/2-1/8}^{\pi/2+1/8}\frac{|w_r|}{w}M_1'(v)\,dv\le 16h^3/49.
		\end{equation}
		For $y_1$ let $e=\sqrt{1-h^2}$ and $A(u)=\sqrt{1-e^2\cos^2u}$, so $dl=A(u)\,du$ by~\eqref{eq:kepler-state} with $a=1$.
		\begin{proofclaim}\label{cl:perimeter}$\max\big\{|\int_0^{2\pi}dl-4|,\int_0^{2\pi}(1+\cos v)\,dl\big\}\le h^2(4+2\pi\log(\pi/(2h)))$.\end{proofclaim}
		\begin{claimproof}
			On $[0,\pi/2]$, $A(u)^2=\sin^2u+h^2\cos^2u\ge\max(h^2,\sin^2u)$ and $\sin u\ge2u/\pi$. Since $A(-u)=A(\pi-u)=A(u)$,
			\begin{equation}\label{eq:drift-arclength}
				\int_0^{2\pi}\frac{du}{A(u)}\le4\left(\int_0^h\frac{du}{h}+\int_h^{\pi/2}\frac{\pi\,du}{2u}\right)=4+2\pi\log\frac{\pi}{2h}.
			\end{equation}
			Since $\int_0^{2\pi}|\sin u|\,du=4$, $A(u)-|\sin u|=h^2\cos^2u/(A(u)+|\sin u|)$ gives
			\[
			0\le\int_0^{2\pi}dl-4=\int_0^{2\pi}\frac{h^2\cos^2u}{A(u)+|\sin u|}\,du\le h^2\int_0^{2\pi}\frac{du}{A(u)}.
			\]
			By~\eqref{eq:ellipse-axes}, $1+\cos v=(1-e)(1+\cos u)/(1-e\cos u)$. Since $A(u+\pi)=A(u)$,
			\begin{equation}\label{eq:arc-half-turn}
				\int_0^{2\pi}\frac{\cos u}{A(u)}\,du
				=\int_0^\pi\left(\frac{\cos u}{A(u)}+\frac{\cos(u+\pi)}{A(u+\pi)}\right)du=0 .
			\end{equation}
			Since $A(u)/(1-e\cos u)=(1+e\cos u)/A(u)$, expanding $(1+\cos u)(1+e\cos u)$ and using~\eqref{eq:arc-half-turn}, $1+e\cos^2u\le1+e$ and $(1-e)(1+e)=h^2$ gives
			\[
			\int_0^{2\pi}(1+\cos v)\,dl=(1-e)\int_0^{2\pi}\frac{1+e\cos^2u}{A(u)}\,du
			\le h^2\int_0^{2\pi}\frac{du}{A(u)} .
			\]
			Apply~\eqref{eq:drift-arclength} to both inequalities.
		\end{claimproof}
		\begin{proofclaim}\label{cl:kernel-mean}$\displaystyle\left|(2\pi)^{-1}\int_0^{2\pi}K\,dM_1-2h/\pi\right|\le6h^3(4+2\pi\log(\pi/(2h)))$.\end{proofclaim}
		\begin{claimproof}
			Since $r_1(\pi+x)=r_1(\pi-x)$, $dl=\sqrt{r_1^2+(r_1')^2}\,dv$ has equal densities at $\pi\pm x$. For $|x|\le\pi/3$, both points lie outside $\mathcal N$, and
			\begin{equation}\label{eq:drift-even-cotangent}
				\tfrac12\bigl(\cot(-\pi/4+x/2)+\cot(-\pi/4-x/2)\bigr)
				=-1/\cos x,\quad |1-1/\cos x|=(1-\cos x)/\cos x .
			\end{equation}
			For $|v-\pi|\le\pi/3$,~\eqref{eq:drift-even-cotangent} with $x=v-\pi$ shows that the mean of $\cot((\pi/2-v)/2)+1$ over the two points $\pi\pm x$ has absolute value $(1-\cos x)/\cos x\le2(1+\cos v)$. For $|v-\pi|>\pi/3$, $1+\cos v\ge1/2$. Off $\mathcal N$, $|\cot((\pi/2-v)/2)|\le\cot(1/16)\le16$ since $\tan u\ge u$ for $0<u<\pi/2$. Thus,
			\begin{equation}\label{eq:drift-cotangent-error}
				\left|\int_{[0,2\pi]\setminus\mathcal N}\cot((\pi/2-v)/2)\,dl+\int_0^{2\pi}dl\right|
				\le34\int_0^{2\pi}(1+\cos v)\,dl .
			\end{equation}
			By~\eqref{eq:kernel-excluded}, \eqref{eq:drift-cotangent-error}, $w\,dM_1=dl$ and Claim~\ref{cl:perimeter},
			\[
			\left|\int_0^{2\pi}K\,dM_1-4h\right|\le h^3\big(32/49+35(4+2\pi\log(\pi/(2h)))\big)
			\le 12\pi h^3(4+2\pi\log(\pi/(2h))).\qedhere
			\]
		\end{claimproof}
		The fourth equation in~\eqref{eq:return-launch} gives $\mu(2H+1)(2h/\pi)/d=W(\alpha+\xi\omega)$. Claims~\ref{cl:kernel-sampling} and~\ref{cl:kernel-mean} therefore yield
		\begin{align}
			\left|\frac{\mu}{d}\sum_{k=-H}^H K(v_k)-W(\alpha+\xi\omega)\right|
			&\le PH^{-4}+\frac{6\mu(2H+1)}d\,h^3(4+2\pi\log(\pi/(2h)))\notag\\
			&= PH^{-4}+3\pi W(\alpha+\xi\omega)h^2(4+2\pi\log(\pi/(2h))).\label{eq:drift-mean-error}\quad\text{\qedhere}
		\end{align}
	\end{proof}
	
	Fix $\sigma\in\{-1,1\}$ and integers $\ell,k$ with $|k|\le H$. For $q=(2H+1)\ell+2k$ with $a_q<\infty$ and~\eqref{eq:prefix-hypothesis} for $0\le j<q$, set
	\begin{equation}\label{eq:unselected-sum}
		S_q=\sum_{\substack{0\le j<q\\j\notin\mathcal S}}\delta_jD_*(\vartheta_\sigma).
	\end{equation}
	The empty sum gives $S_0=0$.
	\begin{technicallemma}\label{cl:orb-drift}
		Let $\ell,k\in\mathbb Z$, $|k|\le H$, and $0\le q=(2H+1)\ell+2k\le(2H+1)B+1$. If $a_q<\infty$ and~\eqref{eq:prefix-hypothesis} holds for $0\le j<q$, then $|S_q-\ell W(\alpha+\xi\omega)|\le W\xi^{3/2}/8+P(1+|k|)H^{-4}$ for each $\sigma\in\{-1,1\}$ in~\eqref{eq:unselected-sum}.
	\end{technicallemma}
	\begin{proof}
		\begin{proofclaim}\label{cl:near-drift}$\displaystyle\sum_{j\in\mathcal U_q}|\delta_jD_*(\vartheta_\sigma)|\le W\xi(2^{O(b)}\xi(1+\log H)+P/H)$.\end{proofclaim}
		\begin{claimproof}
			For $j\in\mathcal U_q$, let $v=\arg Y_1(0)$ for the $Y_1,Y_2$ of $a_j$ and let $\rho(\cdot)=\rho(\cdot\,;Y_i(0),\dot Y_i(0))$ for $i=1$ or $i=2$. Since $v_{k(j)}\in\mathcal N$, Claim~\ref{cl:arc-radius}, Lemma~\ref{cl:orb-prefix} and~\eqref{eq:conjunction-comparison} give $\rho(v),\rho(\vartheta_\sigma)\asymp h^2$ and $|L_i|\asymp h$. Since $L_1>0>L_2$,
			\begin{equation}\label{eq:near-impulse-transversality}
				h^{-1}\asymp\frac{|L_1|}{\|Y_1(0)\|}+\frac{|L_2|}{\|Y_2(0)\|}
				=|n(v)\times U|\le\|U\|\le\sum_{i=1}^2\|\dot Y_i(0)\|\le C/h .
			\end{equation}
			Thus, $\|n_\perp\|=|n(v)\times U|/\|U\|\ge c$. At the state $(Y_i(0),\dot Y_i(0))$ with the position fixed, the gradients with respect to the velocity satisfy $\|\nabla_{\dot x}L\|=\rho(v)$ and $\|\nabla_{\dot x}w_r\|=1$. Differentiating~\eqref{eq:orb-binet} with respect to the velocity gives the first bound below, and~\eqref{eq:near-impulse-transversality} gives the second.
			\begin{subequations}\label{eq:drift-near-kernel}
				\begin{equation}
					\begin{aligned}
						\sup_{\|\delta\dot x\|=1}|\delta\rho(\vartheta_\sigma)|
						&\le C h^4\left(\frac{|\sin(\vartheta_\sigma-v)|}{h}+\frac{\rho(v)}{h^3}\big(1-\cos(\vartheta_\sigma-v)+|\sin(\vartheta_\sigma-v)|\big)\right)\\
						&\le Ch^3|\vartheta_\sigma-v|.
					\end{aligned}
				\end{equation}
				Also,
				\begin{equation}
					\left\|\frac{2\widetilde m_2n_\perp}{D_j\|n_\perp\|^2\|U\|}\right\|\le C\mu h/|D_j|.
				\end{equation}
				Moreover,
				\begin{equation}
					|\vartheta_\sigma-v|\le C(1+\gamma+|k(j)|)/(Hh^3)+PH^{-2}.
				\end{equation}
			\end{subequations}
			The last bound uses Claim~\ref{cl:near-lift} and~\eqref{eq:conjunction-comparison} at $k(j)$, and Claim~\ref{cl:grid-longitude} at $\sigma\gamma$.
			\par By~\eqref{eq:prefix-gap-sum}, the terms $PH^{-2}$ of the last bound and the right sides of~\eqref{eq:orb-impulse}, summed over $0\le j<q$, contribute at most
			\[
			PMH^{-2}\sum_{j=0}^{q-1}|D_j|^{-1}+P(1+\log H)\left(qM+M^2\sum_{j=0}^{q-1}|D_j|^{-2}\right)\le PH^{-4}.
			\]
			By~\eqref{eq:mass-gap-ratio}, $\mu h/(HW^2\xi)\le\xi/\gamma$. By~\eqref{eq:orb-impulse} with $f=\rho(\vartheta_\sigma;\cdot)$ for both bodies, \eqref{eq:drift-near-kernel} and Claim~\ref{cl:sum-inner-gaps},
			\begin{equation*}
				\begin{aligned}
					\frac{1}{W\xi}\sum_{j\in\mathcal U_q}|\delta_jD_*(\vartheta_\sigma)|
					&\le\frac{C\mu h(1+\gamma)}{HW^2\xi}
					\sum_{j\in\mathcal U_q}\frac{(1+|k(j)|)W}{|D_j|}+\frac{P}{H}\\
					&\le 2^{O(b)}\xi(1+\log H)+P/H .\quad\text{\qedhere}
				\end{aligned}
			\end{equation*}
		\end{claimproof}
		
		Fix an integer $0\le j<q$ with $v_{k(j)}\notin\mathcal N$. Let $v$ and $U$ be given by~\eqref{eq:passage-data} for the $Y_1,Y_2$ of $a_j$.
		In the next two claims, $\delta r_1$ is given by~\eqref{eq:ray-velocity-kick} with $v=v_{k(j)}$ and $c=\mu/(r_1-r_2)(v_{k(j)})$.
		\begin{proofclaim}\label{cl:far-drift-increment}$|\delta_jD_*(\vartheta_\sigma)-\delta r_1(\pi/2)|\le P(\mu+H^{-5})$.\end{proofclaim}
		\begin{claimproof}
			Lemma~\ref{cl:orb-prefix} and~\eqref{eq:prefix-hypothesis} give
			\begin{equation}\label{eq:far-inverse-separation}
				\left|D_j^{-1}-[(r_1-r_2)(v_{k(j)})]^{-1}\right|
				=\frac{|D_j-(r_1-r_2)(v_{k(j)})|}{|D_j(r_1-r_2)(v_{k(j)})|}
				\le PH^{-2}(PH)^2\le P .
			\end{equation}
			By~\eqref{eq:ray-width}, $|\vartheta_\sigma-\pi/2|\le|\vartheta_+-\vartheta_-|\le P/H$. By Claim~\ref{cl:radius-differential} on the segment from $(y_1,\dot y_1)(\tau_j^0)$ to $(Y_1,\dot Y_1)(0)$, which satisfies~\eqref{eq:segment-outer} by Lemma~\ref{lm:state-segment}, and by~\eqref{eq:conjunction-comparison},
			\begin{align}
				&\big\|\nabla_v\rho(\vartheta_\sigma;Y_1(0),\dot Y_1(0))
				-\nabla_v\rho(\pi/2;y_1(\tau_j^0),\dot y_1(\tau_j^0))\big\|\notag\\
				&\le P\big(|\vartheta_\sigma-\pi/2|+\|Y_1(0)-y_1(\tau_j^0)\|
				+\|\dot Y_1(0)-\dot y_1(\tau_j^0)\|\big)\le P/H .\label{eq:far-velocity-gradient}
			\end{align}
			Consider~\eqref{eq:orb-impulse} with $f=\rho(\vartheta_\sigma;\cdot)$ for bodies $1$ and $2$. Replacing $\boldsymbol b(v,U)$, $D_j^{-1}$, $\nabla_v\rho(\vartheta_\sigma;Y_1(0),\dot Y_1(0))$ and $(\widetilde m_2,\widetilde m_1)$ by $\boldsymbol b(v_{k(j)},2\boldsymbol v_1^0(v_{k(j)}))$, $[(r_1-r_2)(v_{k(j)})]^{-1}$, $\nabla_v\rho(\pi/2;y_1(\tau_j^0),\dot y_1(\tau_j^0))$ and $(\mu,0)$ turns the main terms into $\delta r_1(\pi/2)$. By Claim~\ref{cl:kick-vector}, \eqref{eq:far-inverse-separation}, \eqref{eq:far-velocity-gradient} and $|D_j|^{-1}\le PH$, the error of these replacements is at most
			\begin{equation}\label{eq:far-impulse-substitution}
				\mu P\left|D_j^{-1}-[(r_1-r_2)(v_{k(j)})]^{-1}\right|
				+\frac{\mu P}{H|D_j|}+\frac{2PH^{-6}}{|D_j|}
				\le P(\mu+H^{-5}).
			\end{equation}
			The right sides of~\eqref{eq:orb-impulse} for the two bodies add at most $P(1+\log H)(M+M^2H^2)\le PH^{-5}$.
		\end{claimproof}
		\begin{proofclaim}\label{cl:far-kernel}$\delta r_1(\pi/2)=(\mu/d)K(v_{k(j)})+O(P\mu)$.\end{proofclaim}
		\begin{claimproof}
			Define $v=v_{k(j)}$ and $s=\pi/2-v$. By~\eqref{eq:radial-difference}, $(r_1-r_2)(v)=d r_1(v)r_2(v)(1-\cos s)$. Since $r_1(\pi/2)=h^2$ and $\sin s/(1-\cos s)=\cot(s/2)$, \eqref{eq:ray-velocity-kick} gives
			\begin{equation}
				\delta r_1(\pi/2)=\frac{\mu r_1(v)}{d r_2(v)}K(v)
				=\frac{\mu}{d}K(v)+\mu r_1(v)(1-\cos s)K(v).
			\end{equation}
			Here $v\notin\mathcal N$. Since $0<r_1\le2$, $h w\le2$ by Claim~\ref{cl:kepler-rates} and $|\cot(s/2)|\le1/\sin(1/16)$, the last term has modulus $\le4\mu(2+2/\sin(1/16))$.
		\end{claimproof}
		For $q=(2H+1)\ell+2k\ge0$, $|2k|\le2H$ gives $\ell\ge0$. Since $\gcd(2,2H+1)=1$, for every integer $t$,
		\begin{equation}\label{eq:complete-offsets}
			\{k(j):t\le j<t+2H+1,\ j\in\mathbb Z\}=[-H,H]\cap\mathbb Z .
		\end{equation}
		By~\eqref{eq:complete-offsets}, $\sum_{j=0}^{(2H+1)\ell-1}K(v_{k(j)})=\ell\sum_{i=-H}^HK(v_i)$, and $|q-(2H+1)\ell|=2|k|$. Hence
		\begin{equation}\label{eq:incomplete-sweep}
			\left|\sum_{j=0}^{q-1}K(v_{k(j)})-\ell\sum_{i=-H}^H K(v_i)\right|
			\le2|k|\sup_v|K(v)|.
		\end{equation}
		For $j\in\mathcal S$, $|k(j)|\le2\gamma$ and Claim~\ref{cl:grid-longitude} give $v_{k(j)}\in\mathcal N$, so $K(v_{k(j)})=0$. For $j\in\mathcal U_q$, $K(v_{k(j)})=0$ and Claim~\ref{cl:near-drift} bounds $\sum_{j\in\mathcal U_q}|\delta_jD_*(\vartheta_\sigma)|$. For the remaining $j\notin\mathcal S$, Claims~\ref{cl:far-drift-increment} and~\ref{cl:far-kernel} give
		\begin{equation}\label{eq:far-drift-sum}
			\sum_{\substack{0\le j<q\\v_{k(j)}\notin\mathcal N}}
			\left|\delta_jD_*(\vartheta_\sigma)-(\mu/d)K(v_{k(j)})\right|
			\le P(B+1)(2H+1)(\mu+H^{-5})\le PH^{-4}.
		\end{equation}
		In~\eqref{eq:incomplete-sweep}, Lemma~\ref{lm:full-drift} bounds $(\mu/d)\sum_{i=-H}^H K(v_i)$ and gives $(\mu/d)\sup_v|K(v)|\le PH^{-4}$. Thus,
		\begin{align*}
			|S_q-\ell W(\alpha+\xi\omega)|
			&\le W\xi\,2^{O(b)}\xi(1+\log H)
			+C\ell W(\alpha+\xi\omega)h^2(1+|\log h|)+P(1+|k|)H^{-4}.
		\end{align*}
		Here $\ell\le B+1<2\beta/\alpha+1$, hence $\ell(\alpha+\xi\omega)\le(2\alpha+1)(\alpha+1)\le6\cdot2^{2b}$. By the first equation in~\eqref{eq:return-launch}, $h^2\le\xi^2/(9\alpha\gamma)$. For an absolute $C$ and $s_b\ge2(C+2)$,
		\begin{equation}\label{eq:drift-normalized-remainder}
			2^{Cb}\xi(1+\log H)\le 2^{(C+1)b}\xi
			=2^{(C+1-s_b/2)b}\sqrt{\xi}\le2^{-b}\sqrt{\xi}\le\sqrt{\xi}/8 .
		\end{equation}
		Indeed $1+|\log h|\le1+\log H\le1+b^3\le2^b$ for $b\ge11$. For an absolute $C$ large enough for both terms of the numerator, $h^2\le\xi^2/(9\alpha\gamma)$ gives
		\[
		\frac{W\xi\,2^{O(b)}\xi(1+\log H)+C'\ell W(\alpha+\xi\omega)h^2(1+|\log h|)}{W\xi}
		\le 2^{Cb}\xi(1+\log H)\le\sqrt{\xi}/8
		\]
		by~\eqref{eq:drift-normalized-remainder}.
	\end{proof}
	
	For $q,q'\in\{0\}\cup\mathcal S$ assume $0\le q\le q'$, $a_{q'}<\infty$, and~\eqref{eq:prefix-hypothesis} for $0\le j<q'$. Let $q=(2H+1)\ell+2k(q)$ and $q'=(2H+1)\ell'+2k(q')$. Both $|k(q)|$ and $|k(q')|$ are at most $2\gamma\le2^{b+1}$ by Claim~\ref{cl:return-clock}. Applying Lemma~\ref{cl:orb-drift} at $q$ and at $q'$, subtracting and dividing by $W\xi$ gives
	\begin{equation}\label{eq:sweep-prefix}
		\left|\frac{S_{q'}-S_q-W\alpha(\ell'-\ell)}{W\xi}-\omega(\ell'-\ell)\right|
		\le 2(\sqrt{\xi}/8+P/H)<\sqrt{\xi}/2 .
	\end{equation}
	For any $0\le q\le (2H+1)B+1$ with $a_q<\infty$ and~\eqref{eq:prefix-hypothesis} for $0\le j<q$, define $f=D_*|_{a_q}-r_1+r_2$ and let $v=\arg Y_1(0)$ for the $Y_1$ of $a_q$, chosen as in Lemma~\ref{cl:orb-prefix}. Set $t=(v_{k(q)}-\vartheta_-)/(\vartheta_+-\vartheta_-)$.
	\begin{claim}\label{cl:ray-interpolation}$\max_{s\in\{0,1,2\}}\|f^{(s)}\|_\infty\le PH^{-2}$.\end{claim}
	\begin{claimproof}
		By~\eqref{eq:prefix-state}, $\|(X_i,\dot X_i)(a_q)-(y_i,\dot y_i)(a_q)\|\le PH^{-2}$ for $i=1,2$. Since $(y_i,\dot y_i)$ satisfies~\eqref{eq:segment-entry}, Lemma~\ref{lm:state-segment} shows that the segment between these two states satisfies~\eqref{eq:segment-outer}. By definition, $f(\varphi)=\sum_{i=1}^2(-1)^{i+1}\big(\rho(\varphi;X_i(a_q),\dot X_i(a_q))-\rho(\varphi;y_i(a_q),\dot y_i(a_q))\big)$. For each integer $s=0,1,2$, Claim~\ref{cl:radius-differential} gives
		\begin{equation}
			\|f^{(s)}\|_\infty\le
			\sum_{i=1}^2\sup\|D_{(x,v)}\partial_\varphi^s\rho\|\,
			\big(\|X_i(a_q)-y_i(a_q)\|+\|\dot X_i(a_q)-\dot y_i(a_q)\|\big)
			\le PH^{-2}.\qedhere
		\end{equation}
	\end{claimproof}
	For a compact interval $J\subset\mathbb R$, distinct $t_0,\ldots,t_m\in J$, $m\ge1$, and $g\in C^{m+1}(J)$, let $L$ be the polynomial of degree at most $m$ interpolating $g$ at these nodes.
	\begin{claim}\label{cl:lagrange-error}$|g(x)-L(x)|\le\sup_J|g^{(m+1)}|\prod_{i=0}^m|x-t_i|/(m+1)!\quad(x\in J)$.\end{claim}
	\begin{claimproof}
		If $x=t_i$, then $g(x)=L(x)$. Otherwise set $d=(g(x)-L(x))/\prod_{i=0}^m(x-t_i)$ and \mbox{$h(t)=g(t)-L(t)-d\prod_{i=0}^m(t-t_i)$}. At $j=0$, use the $m+2$ zeros $x,t_0,\ldots,t_m$. For $0\le j\le m$, let $u_0<\cdots<u_{m+1-j}$ be zeros of $h^{(j)}$ in $J$. Rolle's theorem gives
		\begin{equation}\label{eq:interpolation-rolle}
			\forall i\in\{0,\ldots,m-j\}\ \exists v\in(u_i,u_{i+1}):\ h^{(j+1)}(v)=0.
		\end{equation}
		The intervals in~\eqref{eq:interpolation-rolle} are disjoint. Iterating for $j=0,\ldots,m$ gives $u\in J$ with 
		\[
		0=h^{(m+1)}(u)=g^{(m+1)}(u)-(m+1)!d.
		\]
		Thus,
		\begin{equation}\label{eq:supp-interpolation-remainder}
			|g(x)-L(x)|=\frac{|g^{(m+1)}(u)|}{(m+1)!}\prod_{i=0}^m|x-t_i|
			\le\frac{\sup_J|g^{(m+1)}|}{(m+1)!}\prod_{i=0}^m|x-t_i|.\qedhere
		\end{equation}
	\end{claimproof}
	\begin{claim}\label{cl:affine-probes}$|f(v_{k(q)})-(1-t)f(\vartheta_-)-tf(\vartheta_+)|\le PH^{-2}|v_{k(q)}-\vartheta_-||v_{k(q)}-\vartheta_+|$.\end{claim}
	\begin{claimproof}
		Apply Claim~\ref{cl:lagrange-error} with $m=1$, $g=f$, nodes $\vartheta_-,\vartheta_+$, and $J$ the smallest interval containing $v_{k(q)},\vartheta_-,\vartheta_+$. For the affine function $L$ with $L(\vartheta_\pm)=f(\vartheta_\pm)$, Claim~\ref{cl:ray-interpolation} gives
		\begin{equation}\label{eq:two-ray-error}
			|f(v_{k(q)})-L(v_{k(q)})|\le\tfrac12\|f''\|_\infty
			|v_{k(q)}-\vartheta_-|\,|v_{k(q)}-\vartheta_+| ,
		\end{equation}
		where $L(v_{k(q)})=(1-t)f(\vartheta_-)+tf(\vartheta_+)$.
	\end{claimproof}
	For $|k(q)|\le H^{1/8}$ and $\varphi$ between $v_{k(q)}$ and $v$, \eqref{eq:radial-difference} and Claim~\ref{cl:grid-longitude} give
	\[
	|(r_1-r_2)'(\varphi)|\le Pd|\varphi-\pi/2|\le P(1+|k(q)|)H^{-2}.
	\]
	By~\eqref{eq:conjunction-comparison}, the previous display and Claim~\ref{cl:ray-interpolation} with $D_*'=f'+(r_1-r_2)'$,
	\begin{equation}\label{eq:read-motion}
		|D_*(v)-D_*(v_{k(q)})|\le |v-v_{k(q)}|\sup_{[\min(v,v_{k(q)}),\max(v,v_{k(q)})]}|D_*'|
		\le PH^{-4}(1+|k(q)|).
	\end{equation}
	Let $k=k(q)$ and $t=(v_k-v_{-\gamma})/(v_\gamma-v_{-\gamma})$. For $a,b\in\mathbb R$ and $A(x)=a+bx$,
	\[
	(\gamma-k)A(-\gamma)+(\gamma+k)A(\gamma)=2\gamma A(k).
	\]
	Apply this to $A(x)=\pi/2-2\pi(x+1/3)/((2H+1)h^3)$, for which Claim~\ref{cl:grid-longitude} gives $|v_x-A(x)|\le P(1+|x|)^2/H^2$ at $x\in\{k,\gamma,-\gamma\}$. By~\eqref{eq:ray-width},
	\begin{equation}\label{eq:read-interpolation}
		\begin{aligned}
			\left|t-\frac{k+\gamma}{2\gamma}\right|
			&=\frac{\left|2\gamma v_k-(\gamma-k)v_{-\gamma}-(\gamma+k)v_\gamma\right|}{2\gamma|v_\gamma-v_{-\gamma}|}\\
			&\le\frac{P\big((1+|k|)^2+(1+|k|/\gamma)(1+\gamma)^2\big)}
			{H^2|v_\gamma-v_{-\gamma}|}\le\frac{P(1+|k|)^2}{H}.
		\end{aligned}
	\end{equation}
	For $|k|\le H^{1/8}$, Claim~\ref{cl:grid-longitude} and~\eqref{eq:ray-width} give $\max_{\sigma}|v_k-\vartheta_\sigma|\le P(1+|k|)/H$. Since $D_q=D_*(v)$ and $D_*=f+r_1-r_2$, \eqref{eq:read-motion}, Claim~\ref{cl:affine-probes} and Claim~\ref{cl:reference-gap-expansion} give, with $W^{-1}\le PH^3$,
	\begin{equation}\label{eq:two-ray-gap}
		\begin{aligned}
			&\left|\frac{D_q-(1-t)f(\vartheta_-)-tf(\vartheta_+)}W-(3k+1)^2\right|\\
			&\le \frac{P(1+|k|)H^{-4}+PH^{-2}|v_k-\vartheta_-||v_k-\vartheta_+|}{W}
			+\frac{P(1+|k|)^3}{H}\le\frac{P(1+|k|)^3}{H}.
		\end{aligned}
	\end{equation}
	Fix $i\in\{1,\ldots,4m+1\}$, set $q=(2H+1)\ell_i+2k_i$ and assume $a_q<\infty$ and~\eqref{eq:prefix-hypothesis} for $0\le j<q$.
	Assume $\max(|z^-|,|z^+|)\le2^{Cb}$ at $a_q$ for a fixed $C>0$.
	\begin{claim}\label{cl:orb-read}$|u_i-z^{\operatorname{sgn}(k_i)}|\le3\cdot2^{-21n-1}|z^+-z^-|+P/H$.\end{claim}
	\begin{claimproof}
		Claim~\ref{cl:return-clock} gives $0<|k_i|\le2\gamma\le2^{2b}<H^{1/8}$. By~\eqref{eq:read-interpolation},
		\[
		|t-[k_i>0]|\le\frac12\big||k_i|/\gamma-1\big|+P/H\le 3\cdot2^{-21n}/2+P/H.
		\]
		By~\eqref{eq:normalized-rays} with $\ell=\ell_i$, $f(\vartheta_\sigma)=W\xi z^\sigma+W(\alpha\ell_i-\beta)$. Since $(3k_i+1)^2+\alpha\ell_i-\beta=0$ by~\eqref{eq:grid1} and $D_q=W\xi u_i$, dividing~\eqref{eq:two-ray-gap} by $\xi$ gives
		\begin{equation*}
			|u_i-(1-t)z^--tz^+|\le P(1+|k_i|)^3/(\xi H)\le P/H.
		\end{equation*}
		Using $|z^+-z^-|\le2^{Cb+1}$ gives
		\begin{equation*}
			|u_i-z^{\operatorname{sgn}(k_i)}|\le(3\cdot2^{-21n}/2+P/H)|z^+-z^-|+P/H
			\le (3\cdot2^{-21n}/2)|z^+-z^-|+P/H .\qedhere
		\end{equation*}
	\end{claimproof}
	
	Fix $0\le q\le (2H+1)B$ with $a_q<\infty$ and~\eqref{eq:prefix-hypothesis} for $0\le j<q$. Take $\ell=(q-2k(q))/(2H+1)$ and $\sigma\in\{-1,1\}$.
	\begin{claim}\label{cl:ray-probe-sum}$|(D_*-r_1+r_2)(\vartheta_\sigma)+W(\beta-\alpha\ell)|\le W\xi\,2^{O(b)}+P(1+|k(q)|)H^{-4}$.\end{claim}
	\begin{claimproof}
		By the definitions of $\delta_jD_*$ and $S_q$,
		\[
		\left.D_*(\vartheta_\sigma)\right|_{a_q}=\left.D_*(\vartheta_\sigma)\right|_{a_0}+S_q+\sum_{\substack{0\le j<q\\j\in\mathcal S}}\delta_jD_*(\vartheta_\sigma).
		\]
		By Claim~\ref{cl:first-ray-values} and~\eqref{eq:modified-profile}, $D_*(\vartheta_\sigma)|_{a_0}-(r_1-r_2)(\vartheta_\sigma)+W\beta=-W\xi\big(1+\omega\ell_0-(2-2^{-7n})[\sigma=1]\big)+O(PH^{-4})$. By Lemma~\ref{cl:orb-drift}, $|S_q-W\alpha\ell-W\xi\omega\ell|\le W\xi^{3/2}/8+P(1+|k(q)|)H^{-4}$. By Claim~\ref{cl:orb-kick}, Claim~\ref{cl:return-clock} and $|u_i|^{-1}\le2^{12n+1}$ from~\eqref{eq:prefix-hypothesis},
		\begin{equation*}
			\begin{aligned}
				\sum_{\substack{0\le j<q\\
						j\in\mathcal S}}\frac{|\delta_jD_*(\vartheta_\sigma)|}{W\xi}
				&\le (4m+1)(C2^{12n+1}+P/H)\le2^{O(b)}.
			\end{aligned}
		\end{equation*}
		Also, by $0<\omega<1$, $B<2\alpha$ and $|\ell_0|<2\alpha$,
		\begin{equation*}
			|\omega|(B+1+|\ell_0|)\le2^{O(b)}.
		\end{equation*}
		Adding the three contributions gives
		\begin{equation}
			|(D_*-r_1+r_2)(\vartheta_\sigma)+W(\beta-\alpha\ell)|
			\le W\xi\,2^{O(b)}+P(1+|k(q)|)H^{-4}.
		\end{equation}
	\end{claimproof}
	Next we bound $D_q$ for $q\notin\mathcal S$.
	For $|k(q)|\le H^{1/8}$,~\eqref{eq:read-interpolation} gives $|1-t|+|t|\le C(1+|k(q)|/\gamma)$. In~\eqref{eq:two-ray-gap} write $(1-t)f(\vartheta_-)+tf(\vartheta_+)=(1-t)\big(f(\vartheta_-)-W(\alpha\ell-\beta)\big)+t\big(f(\vartheta_+)-W(\alpha\ell-\beta)\big)+W(\alpha\ell-\beta)$ and bound the two brackets by Claim~\ref{cl:ray-probe-sum}, using $W^{-1}\le PH^3$. This gives
	\begin{equation}\label{eq:unselected-gap}
		\begin{aligned}
			|D_q/W-((3k(q)+1)^2+\alpha\ell-\beta)|
			&\le \xi 2^{O(b)}(1+|k(q)|/\gamma)+P(1+|k(q)|)^3/H .
		\end{aligned}
	\end{equation}
	Assume $q\notin\mathcal S$ and $|k(q)|\le H^{1/8}$ in the next claim.
	\begin{claim}\label{cl:near-gap}$|D_q|\ge W\big([|k(q)|\le2^{2b}]/2+2^{-20}k(q)^2[|k(q)|>2^{2b}]\big)$.\end{claim}
	\begin{claimproof}
		For $|k(q)|\le2^{2b}$,~\eqref{eq:scale-decay} bounds the right side of~\eqref{eq:unselected-gap} by $1/2$. Since $q\ge0$ and $|k(q)|\le H$, $\ell=(q-2k(q))/(2H+1)>-1$ is a nonnegative integer. By~\eqref{eq:grid1},
		\[
		(3k(q)+1)^2+\alpha\ell=\beta
		\ \Longrightarrow\ (k(q),\ell)\in\{(k_i,\ell_i):1\le i\le4m+1\}
		\ \Longrightarrow\ q\in\mathcal S .
		\]
		Thus, $q\notin\mathcal S$ gives $|D_q|/W\ge1-1/2$. Also $B=2\ell_{4m+1}<2\beta/\alpha$ gives
		\[
		10(\beta+\alpha(B+1)+1)\le100(1+\alpha+\beta)<2^{4b}.
		\]
		For $2^{2b}<|k(q)|\le H^{1/8}$ apply~\eqref{eq:unselected-gap}.
		\begin{equation*}
			(3k(q)+1)^2+\alpha\ell-\beta\ge(3|k(q)|-1)^2-\alpha(B+1)-\beta>4k(q)^2.
		\end{equation*}
		Subtracting the right side of~\eqref{eq:unselected-gap} gives
		\begin{equation*}
			|D_q|/(Wk(q)^2)\ge4-2^{O(b)}\xi(1+\gamma^{-1})-8PH^{-7/8}\ge2^{-20}.\qedhere
		\end{equation*}
	\end{claimproof}
	For the next claim assume $|k(q)|>H^{1/8}$.
	\begin{claim}\label{cl:large-offset-gap}$|D_q|\ge [v_{k(q)}\in\mathcal N]\,2^{-20}Wk(q)^2+[v_{k(q)}\notin\mathcal N]\,dh^4/5000$.\end{claim}
	\begin{claimproof}
		By Claim~\ref{cl:ray-probe-sum} at $\vartheta_-$, $|\ell|\le B+1$ and $|k(q)|\le H$ give
		\[
		|(D_*-r_1+r_2)(\vartheta_-)|\le W(\beta+\alpha(B+1)+\xi 2^{O(b)})+P(1+H)H^{-4}\le PH^{-3}.
		\]
		If $v_{k(q)}\in\mathcal N$, Claims~\ref{cl:near-lift} and~\ref{cl:ray-interpolation} give $|v_{k(q)}-\pi/2|\le P(1+|k(q)|)/H$ and 
		\[
		\sup|(D_*-r_1+r_2)'|\le PH^{-2}.
		\]
		
		For all $v$,~\eqref{eq:radial-difference} gives $\sup|(r_1-r_2)'|\le Pd$. Hence,
		\begin{subequations}\label{eq:large-offset-relative}
			\begin{equation}
				\begin{aligned}
					|D_q-(r_1-r_2)(v_{k(q)})|
					&\le |(D_*-r_1+r_2)(\vartheta_-)|+\sup|(D_*-r_1+r_2)'|\,|v-\vartheta_-|+Pd\,|v-v_{k(q)}|\\
					&\le PH^{-3}(1+|k(q)|).
				\end{aligned}
			\end{equation}
			Dividing by $Wk(q)^2$ and using $W^{-1}\le PH^3$ and $|k(q)|>H^{1/8}$ gives
			\begin{equation}
				\frac{|D_q-(r_1-r_2)(v_{k(q)})|}{Wk(q)^2}
				\le P/|k(q)|\le PH^{-1/8}=o(1).
			\end{equation}
		\end{subequations}
		Hence, if $v_{k(q)}\in\mathcal N$, Claim~\ref{cl:orb-grid} and~\eqref{eq:large-offset-relative} give
		\begin{equation}\label{eq:near-arc-dominance}
			\frac{D_q}{Wk(q)^2}\ge 2^{-18}-PH^{-1/8}\ge 2^{-20}.
		\end{equation}
		If $v_{k(q)}\notin\mathcal N$, Claim~\ref{cl:ray-interpolation} and~\eqref{eq:conjunction-comparison} give
		\[
		|D_q-(r_1-r_2)(v_{k(q)})|
		\le\|D_*-r_1+r_2\|_\infty+\|(r_1-r_2)'\|_\infty|v-v_{k(q)}|\le PH^{-2}.
		\]
		Claim~\ref{cl:orb-grid} now gives $|D_q|\ge dh^4/2000-PH^{-2}\ge dh^4/5000$.
	\end{claimproof}
	Fix an integer $0\le q\le(2H+1)B$ outside $\mathcal S$ with $a_q<\infty$ and~\eqref{eq:prefix-hypothesis} for every integer $0\le j<q$.
	\begin{claim}\label{cl:orb-nonroot}
		\[
		\begin{aligned}|D_q|&\ge [v_{k(q)}\notin\mathcal N]dh^4/5000\\&\quad+[v_{k(q)}\in\mathcal N]W\big([|k(q)|\le2^{2b}]/2+2^{-20}k(q)^2[|k(q)|>2^{2b}]\big).\end{aligned}
		\]
	\end{claim}
	\begin{claimproof}
		If $|k(q)|\le H^{1/8}$, Claim~\ref{cl:grid-longitude} gives $v_{k(q)}\in\mathcal N$. Claim~\ref{cl:near-gap} then gives
		\begin{equation}\label{eq:nonroot-small-offset}
			|D_q|\ge W\big([|k(q)|\le 2^{2b}]/2
			+2^{-20}k(q)^2[|k(q)|>2^{2b}]\big).
		\end{equation}
		For $|k(q)|>H^{1/8}\ge2^{2b}$ use Claim~\ref{cl:large-offset-gap}.
	\end{claimproof}
	
	Fix integers $0\le q<q'\le(2H+1)B+1$ with $(q,q')\cap\mathcal S=\varnothing$.
	\begin{technicallemma}\label{lm:between-cuts}
		Suppose $a_q<\infty$ and~\eqref{eq:prefix-hypothesis} holds for all integers $0\le j<q$. If $q\in\mathcal S$, also assume $|D_q|\ge W\xi 2^{-12n-1}$. Then $a_{q'}<\infty$, $\|\widetilde x_i(t)-\widetilde x_{i'}(t)\|>0$ for $1\le i<i'\le3$ and $0\le t\le a_{q'}$, and~\eqref{eq:prefix-hypothesis} holds for every integer $0\le j<q'$.
	\end{technicallemma}
	\begin{proof}
		Fix $q\le j<q'$ integral. Assume $a_j<\infty$ and~\eqref{eq:prefix-hypothesis} for $0\le k<j$. By Lemma~\ref{cl:orb-prefix} with $q=j$, $\tau_j$ is defined, and $(Y_i(0),\dot Y_i(0))$, $i=1,2$, satisfy~\eqref{eq:segment-entry}, $L_1>0>L_2$ and $|D_j|\le P/H$. Since $(q,q')\cap\mathcal S=\varnothing$, $j\in\mathcal S$ implies $j=q$. For $j=q\in\mathcal S$ use the assumption $|D_q|\ge W\xi2^{-12n-1}$. For $j\notin\mathcal S$ use Claim~\ref{cl:orb-nonroot}, which is~\eqref{eq:prefix-hypothesis} at $j$. By the bounds on $W,d,h$ following~\eqref{eq:return-launch},
		\begin{equation}\label{eq:between-cuts-gap-bounds}
			(PH^3)^{-1}\le\min\{W\xi 2^{-12n-1},W/2,2^{-20}W,dh^4/5000\}\le |D_j|\le P/H .
		\end{equation}
		By~\eqref{eq:between-cuts-gap-bounds}, Lemma~\ref{cl:orb-passage} and~\eqref{eq:actual-opposition-unique}, $a_j<a_{j+1}<\infty$ and $\|\widetilde x_i-\widetilde x_{i'}\|>0$ for $1\le i<i'\le3$ on $[a_j,a_{j+1}]$. Induction on $j$ gives $a_{q'}<\infty$. On $[0,a_q]\subseteq\operatorname{dom}\psi_X$, $\|\widetilde x_i-\widetilde x_{i'}\|>0$ for $1\le i<i'\le3$ by the definition of $\operatorname{dom}\psi_X$. By continuity on each closed interval,
		\begin{equation}\label{eq:cut-continuation}
			\min_{a_q\le t\le a_{q'}}\min_{1\le i<i'\le3}\|\widetilde x_i(t)-\widetilde x_{i'}(t)\|
			=\min_{q\le j<q'}\min_{1\le i<i'\le3}\min_{a_j\le t\le a_{j+1}}\|\widetilde x_i(t)-\widetilde x_{i'}(t)\|>0 .\qedhere
		\end{equation}
	\end{proof}
	If $a_{(2H+1)B}<\infty$ and~\eqref{eq:prefix-hypothesis} holds for every $0\le j<(2H+1)B$, then~\eqref{eq:unselected-gap} at $q=(2H+1)B\notin\mathcal S$, where $k(q)=0$ and $\ell=B$, gives $|D_{(2H+1)B}|\le W2^{O(b)}$.
	
	\subsection[Proof of Lemma~\ref*{cl:orb-work}]{Proof of Lemma~\ref{cl:orb-work}}\label{app:energy}
	For $i\in\{1,2\}$ let $\kappa_i=1+\widetilde m_i$ and define $Y_i^0$ by $\ddot Y_i^0=-\kappa_i g(Y_i^0)$ and \[
	(Y_i^0(0),\dot Y_i^0(0))=(X_i(0),\dot X_i(0)).
	\]
	Let $\psi^0=\arg Y_1^0-\arg Y_2^0$ be chosen continuous in $t$ with $\psi^0(0)=\psi_X(0)$. By~\eqref{eq:rounded-launch-energy},
	\[
	\mathcal E_{\kappa_i}(X_i(0),\dot X_i(0))<-1/4.
	\]
	Claim~\ref{cl:initial-state}, \eqref{eq:reference-radius-speed} and $|L_i^0|\ge h/\sqrt{1+dh^2}$ give
	\[
	(-1)^{i+1}(X_i(0)\times\dot X_i(0))
	\ge h/\sqrt{1+dh^2}-PH^{-2}\ge h/2 .
	\]
	Lemma~\ref{cl:elliptic-complete} now gives $Y_i^0$ on $\R$. Since $\kappa_i\le2$, for $t\in\R$,
	\begin{equation*}
		\|Y_i^0(t)\|\le\frac{-\kappa_i}{\mathcal E_{\kappa_i}(X_i(0),\dot X_i(0))}\le8.
	\end{equation*}
	Since $\frac{d}{dt}\arg Y_i^0=(Y_i^0\times\dot Y_i^0)/\|Y_i^0\|^2$ and $Y_i^0\times\dot Y_i^0$ is constant,
	\begin{equation*}
		(\psi^0)'(t)=\sum_{i=1}^2\frac{|X_i(0)\times\dot X_i(0)|}{\|Y_i^0(t)\|^2}\ge\frac1{64}\sum_{i=1}^2|X_i(0)\times\dot X_i(0)|\ge h/64.
	\end{equation*}
	Integration gives $\psi^0(t)\ge\psi^0(0)+th/64$ for $t\ge0$. Since $\psi^0(0)<0$ and $(\psi^0)'>0$, the equation $\psi^0(t)=2\pi(2H+1)B$ has a unique solution. Define
	\begin{equation*}
		t_0=(\psi^0)^{-1}(2\pi (2H+1)B)>0.
	\end{equation*}
	Since $\arg Y_1^0(t_0)-\arg Y_2^0(t_0)=2\pi(2H+1)B$, $\arg Y_1^0(t_0)\equiv\arg Y_2^0(t_0)\pmod{2\pi}$. Define
	\begin{equation*}
		\vartheta=\arg Y_1^0(t_0)\bmod 2\pi\in[0,2\pi).
	\end{equation*}
	Define
	\begin{equation*}
		\omega_i=\frac{X_i(0)\times\dot X_i(0)}{\|Y_i^0(t_0)\|^2}.
	\end{equation*}
	\begin{technicallemma}\label{lm:independent-clocks}
		For $i=1,2$, $0\le t\le H^2$ and $\arg Y_i^0$ continuous with $|\arg Y_i^0(0)-\varphi_i(0)|<\pi$,
		\[
		\|Y_i^0(t)-y_i(t)\|+\|\dot Y_i^0(t)-\dot y_i(t)\|+
		|\arg Y_i^0(t)-\varphi_i(t)|\le PH^{-2}.
		\]
		Moreover, $\psi^0=\arg Y_1^0-\arg Y_2^0$, $t_0=1+2\pi HB+O(P/H)\in(0,H^2)$, $\arg Y_1^0(t_0)=2\pi HB+\vartheta$ and
		\begin{equation}\label{eq:reference-observation-clock}
			|t_0-\tau_{(2H+1)B}^0|+|\vartheta-v_0|\le PH^{-2}.
		\end{equation}
	\end{technicallemma}
	\begin{proof}
		Fix $i\in\{1,2\}$.
		\begin{proofclaim}\label{cl:independent-frequency}$|(-2\mathcal E_{\kappa_i}(X_i(0),\dot X_i(0)))^{3/2}/\kappa_i-(-2E_i^0)^{3/2}|\le P(\mu+H^{-6})$.\end{proofclaim}
		\begin{claimproof}
			Define $E=\mathcal E_{\kappa_i}(X_i(0),\dot X_i(0))$. Equation~\eqref{eq:rounded-launch-energy} gives $|E-E_i^0|\le PH^{-6}+\widetilde m_i/\|X_i(0)\|$. For $(u,k)\in[-1,-1/4]\times[1,2]$,
			\begin{equation}\label{eq:frequency-gradient}
				\nabla_{(u,k)}\frac{(-2u)^{3/2}}k
				=\left(-\frac{3\sqrt{-2u}}k,-\frac{(-2u)^{3/2}}{k^2}\right).
			\end{equation}
			Integrate~\eqref{eq:frequency-gradient} on the segment from $(E_i^0,1)$ to $(E,\kappa_i)$.
			\begin{equation}\label{eq:independent-frequency-error}
				\left|\frac{(-2E)^{3/2}}{\kappa_i}-(-2E_i^0)^{3/2}\right|
				\le3\sqrt2\big(PH^{-6}+\widetilde m_i/\|X_i(0)\|\big)+2\sqrt2\,\widetilde m_i
				\le P(H^{-6}+\mu).\qedhere
			\end{equation}
		\end{claimproof}
		Fix $0\le t\le H^2$.
		\begin{proofclaim}\label{cl:independent-state}$\|Y_i^0(t)-y_i(t)\|+\|\dot Y_i^0(t)-\dot y_i(t)\|\le PH^{-2}$.\end{proofclaim}
		\begin{claimproof}
			For a state $(x,v)$ with $\mathcal E_1(x,v)<0$ and $x\times v\ne0$ let $\mathcal M(x,v)=u-e\sin u$ with $u$ as in~\eqref{eq:kepler-state}. Along $t\mapsto(Y_i^0(t),\dot Y_i^0(t)/\sqrt{\kappa_i})$ and $t\mapsto(y_i(t),\dot y_i(t))$ choose $u$ continuous in $t$, the two values of $\mathcal M$ at $t=0$ differing by a number in $(-\pi,\pi]$. Set
			\begin{equation}\label{eq:independent-anomaly-difference}
				\Delta\mathcal M(t)=
				\mathcal M\big(Y_i^0(t),\dot Y_i^0(t)/\sqrt{\kappa_i}\big)-\mathcal M\big(y_i(t),\dot y_i(t)\big).
			\end{equation}
			At $t=0$, Claim~\ref{cl:initial-state} gives
			\begin{equation}\label{eq:independent-launch-factor}
				\left\|\big(X_i(0),\dot X_i(0)/\sqrt{\kappa_i}\big)-(y_i(0),\dot y_i(0))\right\|
				\le PH^{-2}+\widetilde m_i\|\dot X_i(0)\|\le PH^{-2}.
			\end{equation}
			By Lemma~\ref{lm:state-segment}, the values of $a,e,e_{\rm vec}/e,\mathcal M$ at the two states in~\eqref{eq:independent-launch-factor} differ by at most $PH^{-2}$. By the rescaling before~\eqref{eq:orb-binet}, $t\mapsto(Y_i^0(t),\dot Y_i^0(t)/\sqrt{\kappa_i})$ is the state at time $\sqrt{\kappa_i}\,t$ of a solution of $\ddot x=-g(x)$. Hence $a,e,e_{\rm vec}/e$ are constant along it by Claim~\ref{cl:orb-elements}, and by~\eqref{eq:kepler-parameter-rate} its $\mathcal M$ has $t$-derivative $\operatorname{sgn}(X_i(0)\times\dot X_i(0))\,(-2\mathcal E_{\kappa_i}(X_i(0),\dot X_i(0)))^{3/2}/\kappa_i$. The $t$-derivative of $\mathcal M(y_i,\dot y_i)$ is $\operatorname{sgn}(L_i^0)(-2E_i^0)^{3/2}$, with the same sign. Claim~\ref{cl:independent-frequency} gives
			\begin{equation}\label{eq:independent-anomaly-advance}
				|\Delta\mathcal M(t)|\le PH^{-2}+H^2P(\mu+H^{-6})\le PH^{-2}.
			\end{equation}
			Apply Claim~\ref{cl:elements-to-state} to the states $(Y_i^0(t),\dot Y_i^0(t)/\sqrt{\kappa_i})$ and $(y_i(t),\dot y_i(t))$ with $d=h^2/80$. Replacing $\dot Y_i^0/\sqrt{\kappa_i}$ by $\dot Y_i^0$ adds at most
			\[
			(1-\kappa_i^{-1/2})\|\dot Y_i^0\|\le P\widetilde m_i\le PH^{-2}.\qedhere
			\]
		\end{claimproof}
		Since $\|y_i\|\ge h^2/10$ by~\eqref{eq:segment-entry}, Claims~\ref{cl:independent-state} and~\ref{cl:lifted-chord} on $[0,H^2]$ give
		\[
		|\arg Y_i^0(t)-\varphi_i(t)|\le(10\pi/h^2)\sup_{0\le s\le H^2}\|Y_i^0(s)-y_i(s)\|\le PH^{-2}.
		\]
		The constant $\psi^0-(\arg Y_1^0-\arg Y_2^0)\in2\pi\mathbb Z$ has modulus at most $|\psi_X(0)-\psi_y(0)|+\sum_i|\arg Y_i^0(0)-\varphi_i(0)|\le PH^{-2}<2\pi$, by $\psi^0(0)=\psi_X(0)$, $\psi_y=\varphi_1-\varphi_2$ and the paragraph preceding Claim~\ref{cl:first-opposition}; hence $\psi^0=\arg Y_1^0-\arg Y_2^0$. By the definition of $\tau_j^0$ with $j=(2H+1)B$ and $k(j)=0$, and $\psi_y=\varphi_1-\varphi_2$, $\psi_y(\tau_{(2H+1)B}^0)=2\pi(2H+1)B$. By Claim~\ref{cl:grid-longitude} and~\eqref{eq:reference-clocks},
		\[
		|M_1(v_0)|\le \sup_{|v-\pi/2|\le1/8}(r_1(v)^2/h)\,|v_0-\pi/2|\le P/H.
		\]
		Since $1\le B\le 2\beta/\alpha\le2^{b+1}$,
		\[
		0<\tau_{(2H+1)B}^0=1+2\pi HB+M_1(v_0)\le1+2\pi H\,2^{b+1}+P/H < H^2-1 .
		\]
		Since $\psi^0(t_0)=2\pi(2H+1)B=\psi_y(\tau_{(2H+1)B}^0)$ and $(\psi^0)'\ge h/64$, the bound on $|\arg Y_i^0-\varphi_i|$ gives
		\[
		|t_0-\tau_{(2H+1)B}^0|\le
		\frac{|\psi^0(\tau_{(2H+1)B}^0)-\psi_y(\tau_{(2H+1)B}^0)|}{\inf_{t\in\mathbb R}(\psi^0)'(t)}\le PH^{-2}.
		\]
		By~\eqref{eq:reference-paths} and~\eqref{eq:conjunction-two-clocks} with $k=0$ and $\ell=B$, $\varphi_1(\tau_{(2H+1)B}^0)=v_0+2\pi HB$. Since $|\dot\varphi_1|=h/r_1(\varphi_1)^2\le P$ by~\eqref{eq:reference-radius-speed} and $t_0<H^2$,
		\[
		|\arg Y_1^0(t_0)-2\pi HB-v_0|
		\le |\arg Y_1^0(t_0)-\varphi_1(t_0)|+P|t_0-\tau_{(2H+1)B}^0|\le PH^{-2}.
		\]
		Since $v_0=\pi/2+O(P/H)$, $\arg Y_1^0(t_0)-2\pi HB\in(0,2\pi)$ and equals $\vartheta$. By the definition of $\tau_{(2H+1)B}^0$,
		\begin{equation}
			t_0-1-2\pi HB=M_1(v_0)+O(PH^{-2})=O(P/H).\qedhere
		\end{equation}
	\end{proof}
	\begin{claim}\label{cl:full-passages}$\big(\psi_y(0)+2\pi,|\psi_y(t_0)-2\pi(2H+1)B|\big)\in[h/4,8h]\times[0,PH^{-2}]$.\end{claim}
	\begin{claimproof}
		Claim~\ref{cl:launch-longitude} gives the first component.  Since $\psi^0(t_0)=2\pi(2H+1)B$, $\psi_y=\varphi_1-\varphi_2$ and $0<t_0<H^2$, Lemma~\ref{lm:independent-clocks} gives
		\begin{equation}
			|\psi_y(t_0)-2\pi(2H+1)B|
			\le \sum_{i=1}^2|\varphi_i(t_0)-\arg Y_i^0(t_0)|\le PH^{-2}<\pi.\qedhere
		\end{equation}
	\end{claimproof}
	For $t\in\operatorname{dom}\psi_X$ define
	\begin{equation*}
		E(t)=\mathcal E_{1+H^{-6}}(X_1(t),\dot X_1(t)).
	\end{equation*}
	Define
	\begin{equation*}
		\nu(E)=(-2E)^{3/2}/(1+H^{-6})\quad (E<0).
	\end{equation*}
	Since $E(0)-\mathcal E_1(X_1(0),\dot X_1(0))=-H^{-6}/\|X_1(0)\|$, equation~\eqref{eq:rounded-launch-energy} gives
	\begin{subequations}\label{eq:terminal-energy}
		\begin{equation}
			|E(0)+1/2|\le CH^{-6}/h+CH^{-6}/h^4+CH^{-6}/h^2=o(1).
		\end{equation}
		Hence
		\begin{equation}
			\nu(E(0))=1+o(1).
		\end{equation}
		Also,
		\begin{equation}
			\nu'(E(0))=-3\sqrt{-2E(0)}/(1+H^{-6})=-3+o(1).
		\end{equation}
	\end{subequations}
	
	Assume $a_{(2H+1)B+1}<\infty$ and~\eqref{eq:prefix-hypothesis} for each integer $0\le j\le(2H+1)B$. Define $j_*=\max\mathcal S$. 
	Lemma~\ref{cl:orb-prefix} gives $a_{(2H+1)B+1}\le PBH<H^2$. Thus, Lemma~\ref{lm:independent-clocks} and~\eqref{eq:prefix-state} give
	\begin{equation}\label{eq:independent-tracking}
		\max_{i=1,2}\sup_{0\le t\le a_{(2H+1)B+1}}
		\big(\|X_i(t)-Y_i^0(t)\|+\|\dot X_i(t)-\dot Y_i^0(t)\|\big)\le PH^{-2}.
	\end{equation}
	Since $\psi^0(0)=\psi_X(0)$ and $\|Y_i^0\|\ge|X_i(0)\times\dot X_i(0)|^2/(2\kappa_i)\ge h^2/16$ by Lemma~\ref{cl:elliptic-complete}, Claim~\ref{cl:lifted-chord} and~\eqref{eq:independent-tracking} give
	\begin{subequations}\label{eq:opposition-lift-endpoints}
		\begin{equation}
			\sup_{0\le t\le a_{(2H+1)B+1}}|\psi^0(t)-\psi_X(t)|
			\le PH^{-2}.
		\end{equation}
		Since $\psi_X(a_j)=(2j-1)\pi$,
		\begin{equation}
			\psi^0(a_{(2H+1)B})=(2(2H+1)B-1)\pi+O(PH^{-2}).
		\end{equation}
		Also,
		\begin{equation}
			\psi^0(a_{(2H+1)B+1})=(2(2H+1)B+1)\pi+O(PH^{-2}).
		\end{equation}
	\end{subequations}
	For $a\in\{a_{(2H+1)B},a_{(2H+1)B+1}\}$, \eqref{eq:opposition-lift-endpoints}, $\psi^0(t_0)=2\pi(2H+1)B$ and $0<(\psi^0)'\le\sum_i4\kappa_i^2/|X_i(0)\times\dot X_i(0)|^3\le P$ (Lemma~\ref{cl:elliptic-complete}) give
	\[
	\pi/2\le|\psi^0(a)-2\pi (2H+1)B|=\left|\int_{t_0}^{a}(\psi^0)'(t)\,dt\right|\le P|a-t_0|.
	\]
	By~\eqref{eq:opposition-lift-endpoints}, $\psi^0(a_{(2H+1)B})<\psi^0(t_0)<\psi^0(a_{(2H+1)B+1})$. Since $(\psi^0)'>0$,
	\begin{equation}\label{eq:observation-margin}
		\min(t_0-a_{(2H+1)B},a_{(2H+1)B+1}-t_0)\ge \pi/(2P).
	\end{equation}
	By~\eqref{eq:reference-observation-clock} and~\eqref{eq:conjunction-comparison} at $q=(2H+1)B$,
	\begin{equation}\label{eq:observation-clock}
		|\vartheta-v_0|+|t_0-\tau_{(2H+1)B}|\le PH^{-2}.
	\end{equation}
	By Lemma~\ref{lm:independent-clocks},
	\begin{subequations}\label{eq:return-cuts}
		\begin{equation}
			t_0=1+2\pi HB+O(1).
		\end{equation}
		By the formula for $\tau_{j_*}^0$ and~\eqref{eq:conjunction-comparison} at $q=j_*=(2H+1)\ell_{4m+1}+2k_{4m+1}$,
		\begin{equation}
			\tau_{j_*}=1+2\pi(H\ell_{4m+1}+k_{4m+1})+O(1).
		\end{equation}
		Since $\ell_{4m+1}=B/2$ and $|k_{4m+1}|\le(1+3\cdot2^{-21n})\gamma$, subtraction gives
		\begin{equation}
			(t_0-\tau_{j_*})/t_0=1/2+O((1+\gamma)/(HB))=1/2+o(1).
		\end{equation}
	\end{subequations}
	Assume
	\begin{subequations}\label{eq:energy-gap-hyp}
		\begin{equation}
			|D_j|/(W\xi)>1/3\quad(j\in\mathcal S,\ j<j_*).
		\end{equation}
		\begin{equation}
			2^{-12n-1}\le |D_{j_*}|/(W\xi)\le5\cdot2^{-7n} .
		\end{equation}
	\end{subequations}
	Let $A=\mu Hh\gamma/\xi$ and define
	\[
	\mathcal I=\{j\in\mathbb Z:0\le j\le (2H+1)B,\ |k(j)|\le H^{9/10}\}.
	\]
	For $j\in\mathcal I$, the proof of Claim~\ref{cl:grid-longitude} gives $|v_{k(j)}-\pi/2|<1/8$, and~\eqref{eq:grid-clock-remainder} gives
	\[
	|v_{k(j)}-\pi/2|\le16\pi(1+H^{9/10})/(Hh^3)=o(1).
	\]
	Thus, $v_{k(j)}\in\mathcal N$ for $j\in\mathcal I$, so $\mathcal I\setminus\mathcal S\subseteq\mathcal U_q$ for $q=(2H+1)B+1$ and Claim~\ref{cl:sum-inner-gaps} applies to sums over $\mathcal I\setminus\mathcal S$.
	
	For $(x,v)$ with $x\times v>0$ and $\mathcal E_{1+H^{-6}}(x,v)<0$, let $r(u)$ be the value of $\|z\|$ at $\arg z=u$ for the solution $z$ of $\ddot z=-(1+H^{-6})g(z)$ through $(x,v)$, and define
	\begin{equation}\label{eq:phase-from-ray}
		F(x,v)=\frac{\nu(\|v\|_2^2/2-(1+H^{-6})/\|x\|_2)}{x\times v}
		\int_{\vartheta}^{\arg x}r(u)^2\,du
	\end{equation}
	for any value of $\arg x$. By~\eqref{eq:whole-turn-phase} with $L>0$, replacing $\arg x$ by $\arg x+2\pi j$ adds $2\pi j$ to $F$. Hence the gradient $\nabla_vF$ of $F$ with respect to $v$, at fixed $x$ and $\vartheta$, does not depend on this value.
	
	Fix $(x,v)$ with $L=x\times v>0$ and $\kappa=1+\widetilde m_1$. For the semimajor axis $a$ and eccentricity $e=\|e_{\rm vec}\|$ of the solution of $\ddot z=-\kappa g(z)$ through $(x,v)$, with $e_{\rm vec}$ given below, assume $1/4\le a\le4$, $a(1-e)\ge h^2/20$, $e\ge1/8$. Fix a unit vector $b$, let $f=\arg b-\arg e_{\rm vec}$, and let $u$ be related to $f$ by~\eqref{eq:kepler-lift}. For $w\in\R^2$ and a function $A$ of $(x,v)$, let $\delta A=\left.\frac{d}{dt}A(x,v+tw)\right|_{t=0}$, with $b$ fixed. Differentiating
	\[
	e_{\rm vec}=\big((\|v\|^2-\kappa/\|x\|)x-(x\cdot v)v\big)/\kappa
	\]
	gives
	\begin{equation*}
		\delta e_{\rm vec}=\big(2(v\cdot w)x-(x\cdot w)v-(x\cdot v)w\big)/\kappa.
	\end{equation*}
	Since $e=\|e_{\rm vec}\|$,
	\begin{equation*}
		\delta e=(e_{\rm vec}\cdot\delta e_{\rm vec})/e.
	\end{equation*}
	Since $f=\arg b-\arg e_{\rm vec}$ and $b$ is fixed,
	\begin{equation*}
		\delta f=-(e_{\rm vec}\times\delta e_{\rm vec})/e^2 .
	\end{equation*}
	\begin{claim}\label{cl:anomaly-variation}$\delta u=((1-e^2)\delta f-\sin f\,\delta e)/(\sqrt{1-e^2}(1+e\cos f))$.\end{claim}
	\begin{claimproof}
		By the identity $\cos u-e+\mathrm i\sqrt{1-e^2}\sin u=(1-e\cos u)\exp(\mathrm if)$ before~\eqref{eq:kepler-lift}, $(1+e\cos f)n(u)=(e+\cos f,\sqrt{1-e^2}\sin f)^\top$. Since \mbox{$n(u)\times n(u)=0$} and $n(u)\times\delta n(u)=\delta u$,
		\begin{equation*}
			(1+e\cos f)^2\delta u
			= (e+\cos f)\,\delta(\sqrt{1-e^2}\sin f)-\sqrt{1-e^2}\sin f\,\delta(e+\cos f).
		\end{equation*}
		Use $\delta\sqrt{1-e^2}=-e\,\delta e/\sqrt{1-e^2}$ and $\cos^2 f+\sin^2 f=1$.
		\begin{equation}
			\sqrt{1-e^2}(1+e\cos f)^2\delta u
			= (1+e\cos f)\big((1-e^2)\delta f-\sin f\,\delta e\big).
		\end{equation}
		Divide by $\sqrt{1-e^2}(1+e\cos f)^2>0$.
	\end{claimproof}
	Since $\sin u=\sqrt{1-e^2}\sin f/(1+e\cos f)$ and $1-e\cos u=(1-e^2)/(1+e\cos f)$, Claim~\ref{cl:anomaly-variation} gives
	\begin{equation}\label{eq:anomaly-differential}
		\begin{aligned}
			\delta(u-e\sin u)&=(1-e\cos u)\delta u-\sin u\,\delta e\\
			&=\frac{\sqrt{1-e^2}}{(1+e\cos f)^2}\big((1-e^2)\delta f-(2+e\cos f)\sin f\,\delta e\big).
		\end{aligned}
	\end{equation}
	For any scalar function $A$ defined at $c$ and $d$, let $[A(b)]_{b=c}^{b=d}=A(d)-A(c)$. For a unit vector $b$, $e\cos f=e_{\rm vec}\cdot b$ and $e\sin f=e_{\rm vec}\times b$.
	By~\eqref{eq:kepler-parameter-rate} and $(d/dt)\arg z=L/\|z\|^2$ along the solution $z$ through $(x,v)$, $F(x,v)$ is the value of $u-e\sin u$ at $b=x/\|x\|$ minus its value at $b=n(\vartheta)$. Substituting $\delta e$ and $\delta f$ in~\eqref{eq:anomaly-differential} for these two $b$ and subtracting gives
	\begin{equation}\label{eq:time-gradient}
		\nabla_v F\cdot w =
		-\left[\frac{\sqrt{1-e^2}\big((1-e^2)(e_{\rm vec}\times\delta e_{\rm vec})
			+(2+e_{\rm vec}\cdot b)(e_{\rm vec}\times b)(e_{\rm vec}\cdot\delta e_{\rm vec})\big)}
		{e^2(1+e_{\rm vec}\cdot b)^2}\right]_{b=n(\vartheta)}^{b=x/\|x\|}.
	\end{equation}
	\begin{claim}\label{cl:phase-differential}$\|\nabla_v F\|+\|D_{(x,v)}\nabla_v F\|\le P$.\end{claim}
	\begin{claimproof}
		By the assumptions on $a$ and $e$,
		\begin{equation*}
			h^2/20\le\|x\|\le 2a\le8.
		\end{equation*}
		By~\eqref{eq:kepler-parameter-rate},
		\begin{equation*}
			\|v\|^2=\kappa(2/\|x\|-1/a)\le80h^{-2}.
		\end{equation*}
		For every unit vector $b$,
		\begin{equation*}
			1+e_{\rm vec}\cdot b\ge1-e\ge h^2/(20a)\ge h^2/80.
		\end{equation*}
		Also,
		\begin{equation*}
			\sqrt{1-e^2}\ge h/\sqrt{80}.
		\end{equation*}
		For $\|w\|=1$, $\|\delta e_{\rm vec}\|\le4\|x\|\|v\|/\kappa\le C/h$. In~\eqref{eq:time-gradient} for each of the two $b$ the numerator has absolute value $\le4\|\delta e_{\rm vec}\|$ and its denominator is $\ge(h^2/80)^2/64$. Thus,
		\begin{equation}\label{eq:phase-value-bound}
			\|\nabla_v F\|=\sup_{\|w\|=1}|\nabla_v F\cdot w|
			\le 8\cdot64(80/h^2)^2\,\sup_{\|w\|=1}\|\delta e_{\rm vec}\|\le Ch^{-5}.
		\end{equation}
		Let $w=(1,0)^\top$ or $(0,1)^\top$. By~\eqref{eq:time-gradient}, $\nabla_vF\cdot w$ is obtained from $\kappa$, $n(\vartheta)$ and the coordinates of $(x,v)$ by a fixed number $d$ of operations $+,-,\times,t\mapsto1/t,\sqrt{\cdot}$. The lower bounds for $\|x\|,e,1+e_{\rm vec}\cdot b,\sqrt{1-e^2}$ and $\kappa\ge1$ allow $K=P$ in Claim~\ref{cl:finite-expression}. For each unit vector $u\in\mathbb R^4$ and $0<|\eta|\le(4P^2)^{-d-1}$, that claim with the input $(x,v)$ replaced by $(x,v)+\eta u$ gives
		\begin{equation}\label{eq:phase-gradient-difference-quotient}
			|D_u(\nabla_vF\cdot w)|=\lim_{\eta\to0}
			\frac{|(\nabla_vF\cdot w)((x,v)+\eta u)-(\nabla_vF\cdot w)(x,v)|}{|\eta|}
			\le(4P^2)^d .
		\end{equation}
		Taking the Euclidean norm of the two coordinates in~\eqref{eq:phase-gradient-difference-quotient} gives $\|D\nabla_v F\|\le\sqrt2(4P^2)^d\le P$.
	\end{claimproof}
	Let $z=(z_1,z_2)$ with $z_1,z_2$ differentiable maps from an interval to $\mathbb R^2$, and let $w\in\mathbb R$. At each time $t$ with $z_1(t),z_2(t),z_1(t)-z_2(t)\ne0$ and such that $(x,v)=(z_1(t),\dot z_1(t))$ satisfies $x\times v>0$, $\mathcal E_{1+\widetilde m_1}(x,v)<0$ and $e\ne0$, define
	\begin{subequations}\label{eq:reference-integrand}
		\begin{equation}
			\begin{aligned}
				h_z(t;w)&=-\widetilde m_2\big(\nu'(E(0))w\dot z_1(t)+\nabla_v F(z_1(t),\dot z_1(t))\big)\\
				&\hspace{2em}\cdot\big(g(z_1(t)-z_2(t))+g(z_2(t))\big).
			\end{aligned}
		\end{equation}
		Define
		\begin{equation}
			Z_{\rm far}=\int_{[0,t_0]\cap\,\bigcup_{j\in\mathbb Z:\,|k(j)|>H^{9/10}} I_j(y)}h_y(t;t_0-t)\,dt .
		\end{equation}
	\end{subequations}
	For each $0\le j\le(2H+1)B$ with $a_{j+1}<\infty$, define $\Delta E_j=E(a_{j+1})-E(a_j)$.
	For such $j$, with $Y_1,U,n_\perp$ of~\eqref{eq:passage-data} defined from $a_j$, set $J_j=-\frac{2\widetilde m_2\,\dot Y_1(0)\cdot n_\perp}{\|U\|D_j\|n_\perp\|^2}$.
	For such $j$, let $v=\arg Y_1(0)$ be the value nearest to $v_{k(j)}$ and let $\rho_i(\varphi)=\rho(\varphi;Y_i(0),\dot Y_i(0))$. Let \mbox{$\rho_i=\rho_i(v)$}, \mbox{$w_i=(Y_i(0)\times\dot Y_i(0))/\rho_i$} and $s_i=\rho_i'(v)/\rho_i$. Since $(d/ds)\arg Y_i=(Y_i\times\dot Y_i)/\|Y_i\|^2$ and $(d/ds)\|Y_i\|=\rho_i'(\arg Y_i)\,(d/ds)\arg Y_i$, in the basis $(n(v),n'(v))$, \mbox{$\dot Y_i(0)=(w_i s_i,w_i)$} with $w_1>0>w_2$. Subtraction gives $U=(w_1s_1-w_2s_2,w_1-w_2)$.
	By~\eqref{eq:passage-data},
	\[
	\|n_\perp\|^2=1-\frac{(w_1s_1-w_2s_2)^2}{\|U\|^2}
	=\frac{(w_1-w_2)^2}{\|U\|^2}.
	\]
	Hence, in the same basis, $n_\perp/\|n_\perp\|^2=(1,-(w_1s_1-w_2s_2)/(w_1-w_2))$, and for $i=1,2$
	\begin{equation}\label{eq:projected-velocity}
		\frac{\dot Y_i(0)\cdot n_\perp}{\|n_\perp\|^2}
		=-\frac{w_1w_2}{w_1-w_2}(s_1-s_2).
	\end{equation}
	Since $\rho_1s_1-\rho_2s_2=D_*'(v)$ for $D_*=D_*|_{a_j}$ and $\rho_1-\rho_2=D_j$,
	\begin{equation}\label{eq:work-projection}
		s_1-s_2=(D_*'(v)-s_2D_j)/\rho_1 .
	\end{equation}
	Fix $j\in\mathcal I$ and $i\in\{1,2\}$.
	\begin{claim}\label{cl:inner-geometry}$(h^{-2}\rho_i,\,h|w_i|,\,h\|\dot Y_i(0)\|,\,h\|U\|,\,\|n_\perp\|)=(1,1,\sqrt2,2\sqrt2,1/\sqrt2)+o(1)$.\end{claim}
	\begin{claimproof}
		By Claim~\ref{cl:grid-longitude}, $|v_{k(j)}-\pi/2|\le PH^{-1/10}=o(1)$. Thus, $h^{-2}r_i(v_{k(j)})=1+o(1)$. For $R(v)=(n(v),n'(v))$, the formula $\dot x=(n(u)+e_{\rm vec})^\perp/L$ before Claim~\ref{cl:reference-velocity}, at $u=v_{k(j)}$ with $(L_1^0,e_{{\rm vec},1}^0)=(h,(\sqrt{1-h^2},0))$, gives
		\[
		hR(v_{k(j)})^\top\boldsymbol v_1^0(v_{k(j)})
		=(\sqrt{1-h^2}\sin v_{k(j)},1+\sqrt{1-h^2}\cos v_{k(j)})^\top=(1,1)^\top+o(1).
		\]
		Since $\|R(v)-R(v_{k(j)})\|=2|\sin((v-v_{k(j)})/2)|\le|v-v_{k(j)}|$, \eqref{eq:conjunction-comparison} at $q=j$ and $(y_i,\dot y_i)(\tau_j^0)=(r_i(v_{k(j)})n(v_{k(j)}),\boldsymbol v_i^0(v_{k(j)}))$ give
		\begin{subequations}\label{eq:incoming-polar-errors}
			\begin{equation}
				\big\|hR(v)^\top\dot Y_i(0)-hR(v_{k(j)})^\top\boldsymbol v_i^0(v_{k(j)})\big\|
				\le hPH^{-2}\big(1+\|\boldsymbol v_i^0(v_{k(j)})\|\big)=o(1).
			\end{equation}
			Also,
			\begin{equation}
				|\rho_i-r_i(v_{k(j)})|/h^2\le PH^{-2}/h^2=o(1).
			\end{equation}
		\end{subequations}
		By Claim~\ref{cl:reference-velocity}, $h(\boldsymbol v_1^0+\boldsymbol v_2^0)(v_{k(j)})=O(dh^2)$. Hence,~\eqref{eq:incoming-polar-errors} gives $h(w_i s_i,w_i)=(-1)^{i+1}(1,1)+o(1)$. Subtracting gives
		\[
		h\|U\|=\|(2,2)\|_2+o(1)=2\sqrt2+o(1),\quad
		\|n_\perp\|=\frac{h(w_1-w_2)}{h\|U\|}=\frac{2+o(1)}{2\sqrt2+o(1)} .\qedhere
		\]
	\end{claimproof}
	For $j\in\mathcal I$ and $i=1,2$, $\dot Y_i(0)\cdot n(v)=w_is_i$ and Claim~\ref{cl:inner-geometry} give
	\begin{equation}\label{eq:inner-log-slope}
		|s_i|=\frac{|\dot Y_i(0)\cdot n(v)|}{|w_i|}\le\frac{h\|\dot Y_i(0)\|}{h|w_i|}=\sqrt2+o(1)\le2 .
	\end{equation}
	Fix $j\in\mathcal I$.
	\begin{technicallemma}\label{cl:passage-increment-error}$|\Delta E_j-J_j|\le PH^{-2}|J_j|+PM+2^{30}(1+\log H)\mu^2h^2/D_j^2$.\end{technicallemma}
	\begin{proof}
		With $t-\tau_j=h^3\bar t$ and $x=h^2\bar x$, $d\bar x/d\bar t=h\dot x$, $d^2\bar x/d\bar t^2=h^4\ddot x$ and $g(\bar x)=h^4g(x)$. In the variables $\bar t,\bar x$, $D_j$ becomes $D_j/h^2$ and $E$ becomes $h^2E=\|h\dot X_1\|^2/2-(1+H^{-6})/\|X_1/h^2\|$.
		Claim~\ref{cl:inner-geometry} gives $\rho_i/h^2\ge3/4$, $h\|\dot Y_i(0)\|\le2$, $h\|U\|\le3$ and
		\[
		\frac{h|n(v)\times U|}{1+h\|U\|}=\frac{2}{1+2\sqrt2}+o(1)>1/2.
		\]
		Let $\ddot x=-g(x)$, $r,T>0$ and $T\|\dot x(0)\|+T^2/(2r^2)<\|x(0)\|-r$. For either $\sigma\in\{-1,1\}$ and $0\le t\le T$ such that $\|x(\sigma u)\|\ge r$ for $0\le u\le t$,
		\begin{equation}\label{eq:restart-width}
			\|x(\sigma t)-x(0)\|
			\le t\|\dot x(0)\|+\int_0^t(t-u)\|x(\sigma u)\|^{-2}\,du
			\le T\|\dot x(0)\|+T^2/(2r^2)<\|x(0)\|-r .
		\end{equation}
		Thus, $\|x(\sigma t)\|\ge\|x(0)\|-\|x(\sigma t)-x(0)\|>r$, and $\|\dot x(\sigma t)\|\le\|\dot x(0)\|+T/r^2$. Hence the set of such $t$ is all of $[0,T]$, and by Claim~\ref{cl:collision-continuation} the solution exists on $[-T,T]$ with $\|x\|>r$ there. Let $\bar y_i(s)=Y_i(h^3s)/h^2$. By the first sentence of this proof, $\bar y_i$ solves $\ddot x=-g(x)$, with $\|\bar y_i(0)\|\ge3/4$ and $\|\bar y_i'(0)\|\le2$. For $r=1/2$ and $T=1/64$, $2T+2T^2<1/16<3/4-1/2$, so~\eqref{eq:restart-width} applies and gives $\|\bar y_i'\|\le2+4T<3$ on $[-T,T]$. Let $\psi=\arg Y_1-\arg Y_2$ with $\psi(0)=0$, as in Lemma~\ref{cl:orb-passage}; then $|(d/ds)\psi(h^3s)|\le\sum_i\|\bar y_i'\|/\|\bar y_i\|$. Hence,
		\begin{equation}\label{eq:restart-longitude-window}
			\min_{i,|s|\le T}\|\bar y_i(s)\|\ge3/4-1/16=11/16,\quad
			|\psi(h^3s)-\psi(0)|\le\sum_{i=1}^2\int_0^{|s|}3/(1/2)\,du\le12/64<\pi/4 .
		\end{equation}
		Since $\psi(0)=0$ and $\psi'>0$,~\eqref{eq:restart-longitude-window} gives
		\[
		[ -h^3/128,h^3/128]\subset(\psi^{-1}(-\pi),\psi^{-1}(3\pi/4))
		\subseteq(a_j-\tau_j,a_{j+1}-\tau_j)
		\]
		by Lemma~\ref{cl:orb-passage}. Fix $t=\tau_j-h^3/128$.
		\begin{proofclaim}\label{cl:restart-states}$\max_{i=1,2}(\|X_i(t)-Y_i(-h^3/128)\|+\|\dot X_i(t)-\dot Y_i(-h^3/128)\|)\le PM$.\end{proofclaim}
		\begin{claimproof}
			For $s\in[a_j,t]$, $|s-\tau_j|\ge h^3/128>h^5$. Claim~\ref{cl:passage-clearance} and~\eqref{eq:passage-state} give
			\[
			\|X_1(s)-X_2(s)\|\ge\tfrac12\|Y_1(s-\tau_j)-Y_2(s-\tau_j)\|\ge1/P .
			\]
			Thus, by~\eqref{eq:relative-force} and $\|X_i(s)\|\ge\|Y_i(s-\tau_j)\|-PH^{-2}\ge h^2/20$, $\|\ddot X_i+g(X_i)\|\le PM$ on $[a_j,t]$. At $a_j$, $(X_i,\dot X_i)=(Y_i,\dot Y_i)(a_j-\tau_j)$. By~\eqref{eq:passage-variation}, Claim~\ref{cl:flow-velocity} and~\eqref{eq:passage-flow},
			\begin{equation}\label{eq:restart-entry-error}
				\|(X_i,\dot X_i)(t)-(Y_i,\dot Y_i)(-h^3/128)\|
				\le PM\int_{a_j}^t\|D_v\phi_{t-s}(X_i(s),\dot X_i(s))\|\,ds\le PM .\qedhere
			\end{equation}
		\end{claimproof}
		Let $\widehat\tau_j$ be the first time $\tau>t$ at which the positions of $\phi_{\tau-t}(X_1(t),\dot X_1(t))$ and $\phi_{\tau-t}(X_2(t),\dot X_2(t))$ are positive multiples of each other; it exists by the proof of Claim~\ref{cl:restart-conjunction}. Set
		\begin{equation}\label{eq:restarted-unit-conics}
			(\widehat Y_i(s),\dot{\widehat Y}_i(s))=\phi_{s+\widehat\tau_j-t}(X_i(t),\dot X_i(t)).
		\end{equation}
		Let $\widehat D,\widehat U$ be the $D,U$ of~\eqref{eq:passage-data} for $\widehat Y_1,\widehat Y_2$.
		\begin{proofclaim}\label{cl:restart-conjunction}$|\widehat\tau_j-\tau_j|+\max_{i=1,2}(\|\widehat Y_i(0)-Y_i(0)\|+\|\dot{\widehat Y}_i(0)-\dot Y_i(0)\|)\le PM$.\end{proofclaim}
		\begin{claimproof}
			Let $\widehat\psi(\tau)$ be the difference of the arguments of the positions of $\phi_{\tau-t}(X_1(t),\dot X_1(t))$ and $\phi_{\tau-t}(X_2(t),\dot X_2(t))$, continuous in $\tau$ with $\widehat\psi(t)=\psi_X(t)$. The continuous $\arg Y_1-\arg Y_2$ that equals $\psi_X(a_j)$ at $s=a_j-\tau_j$ equals $2\pi j$ at $s=0$ and has derivative $\sum_i|Y_i\times\dot Y_i|/\|Y_i\|^2\ge2(h/4)/4^2$ by~\eqref{eq:segment-entry}. By Claim~\ref{cl:restart-states} and Claim~\ref{cl:lifted-chord} applied to $(X_i,Y_i(\cdot-\tau_j))$ on $[a_j,t]$,
			\[
			2\pi j-\widehat\psi(t)\ge
			\int_{-h^3/128}^0\sum_{i=1}^2\frac{|Y_i(s)\times\dot Y_i(s)|}{\|Y_i(s)\|^2}\,ds-PM
			\ge h^4/4096-PM>0 .
			\]
			By Lemma~\ref{lm:state-segment} with $z=(Y_i,\dot Y_i)(-h^3/128)$, Claim~\ref{cl:restart-states} and Claim~\ref{cl:orb-elements}, each $\phi_{\tau-t}(X_i(t),\dot X_i(t))$ satisfies~\eqref{eq:segment-outer}, so $\inf\widehat\psi'\ge1/P$. Thus,
			\[
			\widehat\tau_j=\widehat\psi^{-1}(2\pi j)>t.
			\]
			Claim~\ref{cl:restart-states}, Claim~\ref{cl:flow-velocity}, \eqref{eq:passage-flow} and Claim~\ref{cl:lifted-chord} on $[t,\tau_j]$ give
			\begin{equation*}
				|\widehat\tau_j-\tau_j|\le|\widehat\psi(\tau_j)-2\pi j|/\inf\widehat\psi'\le PM.
			\end{equation*}
			By Claim~\ref{cl:restart-states}, Claim~\ref{cl:flow-velocity}, \eqref{eq:passage-flow} and $\|\dot Y_i\|+\|\ddot Y_i\|\le P$,
			\begin{equation*}
				\max_i\big(\|\widehat Y_i(0)-Y_i(0)\|+\|\dot{\widehat Y}_i(0)-\dot Y_i(0)\|\big)
				\le P(M+|\widehat\tau_j-\tau_j|)\le PM .\qedhere
			\end{equation*}
		\end{claimproof}
		Let $\widehat v$ be the value of $\arg\widehat Y_1(0)$ nearest to $v$. Claim~\ref{cl:restart-conjunction} and~\eqref{eq:angular-chord} give
		\begin{equation*}
			|\widehat v-v|+|\widehat D-D_j|+\|\widehat U-U\|\le PM.
		\end{equation*}
		By Claim~\ref{cl:inner-geometry}, $|n(v)\cdot U^\perp|=\|U\|\|n_\perp\|\ge1/P$. Hence
		\begin{equation*}
			|n(\widehat v)\cdot\widehat U^\perp|\ge |n(v)\cdot U^\perp|-\|U\||\widehat v-v|-\|\widehat U-U\|\ge1/(2P).
		\end{equation*}
		Claim~\ref{cl:impulse-continuity} gives $\|\boldsymbol b(\widehat v,\widehat U)-\boldsymbol b(v,U)\|\le PM$. By~\eqref{eq:passage-entry}, $|\widehat D-D_j|/|D_j|\le PMH^3\le PH^{-2}<1/2$, so $|\widehat D|\ge|D_j|/2>0$. Define $\widehat n_\perp$ by~\eqref{eq:passage-data} with $(\widehat v,\widehat U)$ in place of $(v,U)$, and
		\begin{equation}\label{eq:restarted-energy-impulse}
			\widehat J=-\frac{2\widetilde m_2\,\dot{\widehat Y}_1(0)\cdot\widehat n_\perp}
			{\widehat D\|\widehat U\|\|\widehat n_\perp\|^2}.
		\end{equation}
		\begin{proofclaim}\label{cl:restart-work}$|\widehat J-J_j|\le PH^{-2}|J_j|+PM$.\end{proofclaim}
		\begin{claimproof}
			By~\eqref{eq:impulse-vector} and $n_\perp/(\|U\|\|n_\perp\|^2)=\boldsymbol b(v,U)$,
			\begin{subequations}\label{eq:restart-work-pair}
				\begin{equation}
					D_jJ_j=-2\widetilde m_2\,\dot Y_1(0)\cdot\boldsymbol b(v,U).
				\end{equation}
				Also,
				\begin{equation}
					\widehat D\widehat J=-2\widetilde m_2\,\dot{\widehat Y}_1(0)\cdot\boldsymbol b(\widehat v,\widehat U).
				\end{equation}
			\end{subequations}
			Subtract~\eqref{eq:restart-work-pair}. By Claim~\ref{cl:restart-conjunction} and $\|\boldsymbol b(\widehat v,\widehat U)\|=|n(\widehat v)\cdot\widehat U^\perp|^{-1}\le2P$,
			\begin{equation*}
				|\widehat D\widehat J-D_jJ_j|
				\le2\widetilde m_2\big(2P\|\dot{\widehat Y}_1(0)-\dot Y_1(0)\|+\|\dot Y_1(0)\|PM\big)\le P\widetilde m_2 M.
			\end{equation*}
			Since $|\widehat D|\ge|D_j|/2$ and $\widetilde m_2/|D_j|\le PH^{-2}$,
			\begin{equation*}
				|\widehat J-J_j|\le 2\big(|\widehat D-D_j|\,|J_j|+P\widetilde m_2 M\big)/|D_j|\le PH^{-2}|J_j|+PM .\qedhere
			\end{equation*}
		\end{claimproof}
		Let $\bar x$ solve $\bar x''=-g(\bar x)$ with $\|\bar x(\tau)\|\ge1/4$ for $|\tau|\le1/64$, and let $D_{\bar x'(0)}$ denote the derivative with respect to the initial velocity at fixed initial position.
		Fix $0<|\tau|\le1/64$.
		\begin{proofclaim}\label{cl:scaled-flow}$\max\{\|D_{\bar x'(0)}\bar x'(\tau)\|,\,|\tau|^{-1}\|D_{\bar x'(0)}\bar x(\tau)\|\}\le2$.\end{proofclaim}
		\begin{claimproof}
			Let $Y(\tau)=D_{\bar x'(0)}\bar x(\tau)$ and $\mathcal B=\sup_{|s|\le1/64}\|Y'(s)\|$. Differentiating $\bar x''=-g(\bar x)$ with respect to $\bar x'(0)$ gives 
			\[
			Y''=-Dg(\bar x)Y
			\]
			with $Y(0)=0$ and $Y'(0)=I_2$. Hence, $\|Y(s)\|\le |s|\mathcal B$. Since $\|Dg(\bar x)\|\le2(1/4)^{-3}=128$,
			\begin{equation}
				\mathcal B\le1+128\mathcal B\int_0^{1/64}s\,ds=1+\mathcal B/64.
			\end{equation}
			Thus, $\mathcal B\le64/63<2$ and $\|Y(\tau)\|\le2|\tau|$.
		\end{claimproof}
		Define
		\begin{equation*}
			\bar X_i(\tau)=h^{-2}X_i(\widehat\tau_j+h^3\tau).
		\end{equation*}
		\begin{equation*}
			\bar Y_i(\tau)=h^{-2}\widehat Y_i(h^3\tau).
		\end{equation*}
		By Claim~\ref{cl:restart-conjunction}, for $i=1,2$,
		\begin{equation}\label{eq:scaled-conjunction-data}
			h^{-2}\|\widehat Y_i(0)-Y_i(0)\|+h\|\dot{\widehat Y}_i(0)-\dot Y_i(0)\|
			\le(h^{-2}+h)PM=o(1).
		\end{equation}
		By~\eqref{eq:scaled-conjunction-data} and Claim~\ref{cl:inner-geometry}, $h\|\dot{\widehat Y}_i(0)\|\le2$, $h\|\widehat U\|\le3$ and
		\[
		\frac{h|n(\widehat v)\times\widehat U|}{1+h\|\widehat U\|}
		=\frac{2}{1+2\sqrt2}+o(1)>1/2 .
		\]
		Define $\eta=|\widehat D|/h^2>0$. Define
		\[
		l(\tau)=(\widehat D/h^2)n(\arg\widehat Y_1(0))+\tau h\widehat U.
		\]
		Claim~\ref{cl:passage-line} gives $\|l(\tau)\|\ge(\eta+|\tau|)/2$. By~\eqref{eq:scaled-conjunction-data} and Claim~\ref{cl:inner-geometry}, $\|\bar Y_i(0)\|>3/4$ for $i=1,2$. With $r=1/2$ and $T=1/64$, \eqref{eq:restart-width} gives
		\begin{equation}\label{eq:restart-segment-radius}
			\|\bar Y_i(\tau)-\bar Y_1(0)\|\le 2T+2T^2+\eta<1/4
			\quad(|\tau|\le T).
		\end{equation}
		On the ball $\|x-\bar Y_1(0)\|\le1/4$, $\|Dg\|\le2(3/4-1/4)^{-3}=16$. Apply Claim~\ref{cl:chord-remainder} to $y=\bar Y_1-\bar Y_2$ with $L=16$, $a=1/64$, $y(0)=l(0)$ and $y'(0)=h\widehat U$, $h\|\widehat U\|\le3$, and then Claim~\ref{cl:passage-line}.
		\begin{equation}\label{eq:restart-chord}
			\|(\bar Y_1-\bar Y_2)(\tau)-l(\tau)\|
			\le48\tau^2(\eta+|\tau|)\le\tfrac12\|l(\tau)\| .
		\end{equation}
		By Claim~\ref{cl:restart-conjunction}, $|\widehat\tau_j-\tau_j|/h^3=o(1)<1/256$. The interval
		\[
		I=\{\tau:|h^3\tau+\widehat\tau_j-\tau_j|\le h^3/128\}\subset[-1/64,1/64]
		\]
		has length $1/64$. By~\eqref{eq:restarted-unit-conics}, $(\bar X_i,\bar X_i')=(\bar Y_i,\bar Y_i')$ at $\tau=\inf I$, which corresponds to the time $\tau_j-h^3/128$. For each $\tau\in I$, \eqref{eq:restart-longitude-window} for $Y_i$ and~\eqref{eq:passage-state} give
		\begin{equation*}
			\min_i\|\bar X_i(\tau)\|\ge 11/16-PH^{-2}/h^2\ge1/2.
		\end{equation*}
		Also,
		\begin{equation*}
			\max_i\|\bar X_i'(\tau)\|\le3+hPM/|D_j|\le4.
		\end{equation*}
		Since $4/64+8/64^2<1/2-1/4$, \eqref{eq:restart-width} with $r=1/4$ and $T=1/64$ applies to the solution of $\bar x''=-g(\bar x)$ through each state $(\bar X_i(\tau),\bar X_i'(\tau))$, $\tau\in I$. This gives the hypothesis $\|\bar x\|\ge1/4$ of Claim~\ref{cl:scaled-flow} for every flow used in~\eqref{eq:passage-variation} below. By Claim~\ref{cl:restart-conjunction}, $\eta\le2P/(Hh^2)=o(1)$ and $M\eta^{-1}\le PH^{-2}$.
		For $t\in I$, the denominator below is positive by~\eqref{eq:restart-chord}. Define
		\begin{equation}\label{eq:scaled-exit-time}
			R(t)=\frac{\|(\bar X_1-\bar X_2)(t)-(\bar Y_1-\bar Y_2)(t)\|}{\|(\bar Y_1-\bar Y_2)(t)\|},\quad
			\tau_0=\min\big(\{t\in I:R(t)=1/2\}\cup\{\sup I\}\big).
		\end{equation}
		Since $R$ is continuous and $R(\inf I)=0$,~\eqref{eq:scaled-exit-time} gives $R(t)\le1/2$ for $\inf I\le t\le\tau_0$. There~\eqref{eq:restart-chord} gives
		\begin{equation*}
			\|\bar X_1-\bar X_2\|\ge\tfrac12\|\bar Y_1-\bar Y_2\|\ge \tfrac18 (\eta+|\tau|).
		\end{equation*}
		By~\eqref{eq:relative-force} written in $\tau$ and $\bar X_i$, and $\|\bar X_i\|\ge1/2$,
		\begin{equation*}
			\|\bar X_i''+g(\bar X_i)\|\le64M\big(1+(\eta+|\tau|)^{-2}\big).
		\end{equation*}
		Apply~\eqref{eq:passage-variation} to $z=\bar X_i$, together with Claim~\ref{cl:scaled-flow} and~  \eqref{eq:force-moments} with $(d,R,a)$ there equal to $(\eta,1/64,\inf I)$. Then
		\begin{subequations}\label{eq:scaled-clearance}
			\begin{equation}
				\|\bar X_i'(\tau)-\bar Y_i'(\tau)\|
				\le128M\int_{\inf I}^\tau(1+(\eta+|s|)^{-2})\,ds\le512M\,\eta^{-1}.
			\end{equation}
			Also,
			\begin{equation}
				\begin{aligned}
					\|\bar X_i(\tau)-\bar Y_i(\tau)\|
					&\le128M\int_{\inf I}^\tau(\tau-s)(1+(\eta+|s|)^{-2})\,ds\\
					&\le512M\big(1+\log(1/\eta)+\max(0,\tau)/\eta\big).
				\end{aligned}
			\end{equation}
			Add the bounds for $i=1,2$ and use $\|\bar Y_1-\bar Y_2\|\ge(\eta+|\tau|)/4$ from~\eqref{eq:restart-chord}. Then
			\begin{equation}
				\frac{\|(\bar X_1-\bar X_2)-(\bar Y_1-\bar Y_2)\|}{\|\bar Y_1-\bar Y_2\|}
				\le2^{13}M(1+\log(1/\eta))\,\eta^{-1}\le PH^{-2}<1/2 .
			\end{equation}
		\end{subequations}
		By~\eqref{eq:scaled-exit-time} and~\eqref{eq:scaled-clearance},
		\[
		\{t\in I:R(t)=1/2\}\ne\varnothing\ \Longrightarrow\ 1/2=R(\tau_0)\le PH^{-2}<1/2 .
		\]
		Thus, $\tau_0=\sup I$ and~\eqref{eq:scaled-clearance} holds throughout $I$.
		\begin{proofclaim}\label{cl:central-work}$h^2|[E]_{\tau_j-h^3/128}^{\tau_j+h^3/128}-\widehat J|\le2^{26}M(1+\log H)(1+M\eta^{-2})$.\end{proofclaim}
		\begin{claimproof}
			We bound three integrals over $I$.
			By~\eqref{eq:gravity-difference} with $(x,y)=(\bar Y_1-\bar Y_2,\bar X_1-\bar X_2)$, \eqref{eq:scaled-clearance} and $\|\bar Y_1-\bar Y_2\|\ge(\eta+|\tau|)/4$ from~\eqref{eq:restart-chord},
			\begin{equation*}
				\begin{aligned}
					\int_I\|g(\bar X_1-\bar X_2)-g(\bar Y_1-\bar Y_2)\|\,d\tau
					&\le2^{20}M\int_I(1+\log(1/\eta)+\max(0,\tau)/\eta)(\eta+|\tau|)^{-3}\,d\tau\\
					&\le2^{21}M(1+\log(1/\eta))\,\eta^{-2}.
				\end{aligned}
			\end{equation*}
			By~\eqref{eq:gravity-difference} with $(x,y)=(l,\bar Y_1-\bar Y_2)$, $\|l(\tau)\|\ge(\eta+|\tau|)/2$ and~\eqref{eq:restart-chord},
			\begin{equation*}
				\int_I\|g(\bar Y_1-\bar Y_2)-g(l)\|\,d\tau
				\le2^{13}\int_I\tau^2 (\eta+|\tau|)^{-2}\,d\tau\le128.
			\end{equation*}
			By~\eqref{eq:scaled-clearance},
			\begin{equation*}
				\begin{aligned}
					\int_I\frac{\|\bar X_1'(\tau)-\bar Y_1'(0)\|}{(\eta+|\tau|)^2}\,d\tau
					&\le\int_I (4|\tau|+512M\,\eta^{-1})(\eta+|\tau|)^{-2}\,d\tau\\
					&\le8(1+\log(1/\eta))+1024M\,\eta^{-2}.
				\end{aligned}
			\end{equation*}
			Here $\|\bar Y_1'(\tau)-\bar Y_1'(0)\|\le4|\tau|$ since $\|\bar Y_1''\|\le4$. For the first integral Claim~\ref{cl:passage-integral} gives
			\[
			\int_0^\infty\frac{1+\log(1/\eta)+s\,\eta^{-1}}{(\eta+s)^3}\,ds
			=\frac{2+\log(1/\eta)}{2\eta^2}.
			\]
			At both endpoints of $I$, $|\tau|\ge1/128-|\widehat\tau_j-\tau_j|/h^3\ge1/256$.
			Since $[-1/256,1/256]\subset I$, $\widetilde m_2\le M$, $\|\bar Y_1'(0)\|\le2$ and $\|l(\tau)\|\ge|\tau|/2$, $\widetilde m_2\big|\bar Y_1'(0)\cdot\int_{\mathbb R\setminus I}g(l(\tau))\,d\tau\big|$ is bounded by
			\[
			8M\int_{|\tau|\ge1/256}|\tau|^{-2}\,d\tau=4096M .
			\]
			Substitution of $(D,U)=(\widehat D/h^2,h\widehat U)$ in Claim~\ref{cl:linear-impulse} gives
			\[
			-\widetilde m_2\,\bar Y_1'(0)\cdot\int_{\mathbb R}g(l(\tau))\,d\tau
			=-\frac{2\widetilde m_2 h^2\,\dot{\widehat Y}_1(0)\cdot\widehat n_\perp}{\widehat D\|\widehat n_\perp\|^2\|\widehat U\|}
			=h^2\widehat J .
			\]
			By~\eqref{eq:relative-force}, $dt=h^3\,d\tau$, $\dot X_1=h^{-1}\bar X_1'$ and $g(h^2z)=h^{-4}g(z)$ at $z\ne0$,
			\begin{equation}\label{eq:restart-scaled-energy}
				h^2[E]_{\tau_j-h^3/128}^{\tau_j+h^3/128}
				=-\widetilde m_2\int_I\bar X_1'\cdot\big(g(\bar X_1-\bar X_2)+g(\bar X_2)\big)\,d\tau.
			\end{equation}
			The term with $g(\bar X_2)$ in~\eqref{eq:restart-scaled-energy} satisfies
			\begin{equation}\label{eq:restart-indirect-work}
				\widetilde m_2\left|\int_I\bar X_1'\cdot g(\bar X_2)\,d\tau\right|
				\le M|I|\sup_I\|\bar X_1'\|\sup_I\|\bar X_2\|^{-2}\le16M|I|.
			\end{equation}
			For the term with $g(\bar X_1-\bar X_2)$ use $\|g(l(\tau))\|\le4(\eta+|\tau|)^{-2}$. Since $\eta=|\widehat D|/h^2\ge(2PH^3h^2)^{-1}$ and $2P\le H$,
			\begin{equation}\label{eq:restart-log-constant}
				\log(1/\eta)\le\log(2PH^3h^2)\le4\log H.
			\end{equation}
			In~\eqref{eq:restart-scaled-energy} replace $g(\bar X_1-\bar X_2)$ by $g(l)$ and $\bar X_1'$ by $\bar Y_1'(0)$, extend the integral to $\mathbb R$, and use~\eqref{eq:restart-indirect-work}. By the three integrals over $I$ bounded above, the bound $4096M$ for $\mathbb R\setminus I$ and~\eqref{eq:restart-log-constant}, the total error is $M(1+\log H)(1+M\eta^{-2})$ times at most 
			\[
			2^{25}+512+128+4096+4096+16<2^{26}.\qedhere
			\]
			
		\end{claimproof}
		Take $J=\{t\in[a_j,a_{j+1}]:|t-\tau_j|\ge h^3/128\}$. Claim~\ref{cl:passage-clearance} and~\eqref{eq:passage-state} give
		\[
		\inf_{t\in J}\min\{\|X_1(t)-X_2(t)\|,\|X_1(t)\|,\|X_2(t)\|\}\ge1/P .
		\]
		Differentiating $E$ by~\eqref{eq:relative-force} gives
		\[
		\int_J|\dot E(t)|\,dt
		\le\widetilde m_2|J|\sup_J\|\dot X_1\|
		\left(\sup_J\|X_1-X_2\|^{-2}+\sup_J\|X_2\|^{-2}\right)\le PM .
		\]
		Since $\Delta E_j=[E]_{\tau_j-h^3/128}^{\tau_j+h^3/128}+\int_J\dot E(t)\,dt$, Claim~\ref{cl:central-work} divided by $h^2$, Claim~\ref{cl:restart-work}, $M\le2\mu$ and $|\widehat D|\ge|D_j|/2$ give
		\begin{equation*}
			\begin{aligned}
				|\Delta E_j-J_j|&\le PH^{-2}|J_j|+PM+
				2^{26}h^{-2}(1+\log H)(M+M^2\,\eta^{-2})\\
				&\le PH^{-2}|J_j|+PM+2^{30}(1+\log H)\mu^2h^2/D_j^2 .
			\end{aligned}
		\end{equation*}
		Here $\eta^{-2}=h^4/\widehat D^2\le4h^4/D_j^2$.
	\end{proof}
	
	\begin{technicallemma}\label{cl:orb-work}
		Suppose $a_{(2H+1)B+1}<\infty$, each integer $0\le j\le(2H+1)B$ satisfies~\eqref{eq:prefix-hypothesis}, and $D_j$, $j\in\mathcal S$, satisfy~\eqref{eq:energy-gap-hyp}. Then
		\begin{equation*}
			|\Delta E_{j_*}u_{4m+1}|/A=9/(\pi\sqrt2)+o(1).
		\end{equation*}
		Moreover,
		\begin{equation*}
			\sum_{j\in\mathcal I\setminus\{j_*\}}|\Delta E_j|\le25mA .
		\end{equation*}
	\end{technicallemma}
	\begin{proof}
		Fix $j\in\mathcal I$. Let $\rho_i,w_i,s_i,v$ be defined from $a_j$ as before~\eqref{eq:work-projection}.
		\begin{proofclaim}\label{cl:reference-work-slope}$|(r_1-r_2)'(v_{k(j)})|/(WHh^3|k(j)+1/3|)=18/\pi+o(1)$.\end{proofclaim}
		\begin{claimproof}
			For $s=v_{k(j)}-\pi/2$ and $|k(j)|\le H^{9/10}$, Claim~\ref{cl:grid-longitude} gives
			\begin{equation*}
				|s|=\frac{2\pi|k(j)+1/3|}{(2H+1)h^3}\big(1+O(PH^{-1/10})\big)\le PH^{-1/10}.
			\end{equation*}
			Differentiating~\eqref{eq:radial-difference} and using Claim~\ref{cl:arc-radius} and $r_1(\pi/2)r_2(\pi/2)=h^4$,
			\begin{equation*}
				(r_1-r_2)'(v_{k(j)})=d(r_1r_2)'(1-\cos s)+dr_1r_2\sin s
				=dh^4s(1+O(|s|)).
			\end{equation*}
			Hence, by the third equation in~\eqref{eq:return-launch},
			\begin{equation}
				\frac{|(r_1-r_2)'(v_{k(j)})|}{WHh^3|k(j)+1/3|}
				=\frac{2\pi d}{(2H+1)WHh^2}(1+o(1))
				=\frac{9(2H+1)}{\pi H}(1+o(1)).
			\end{equation}
			Here $|k(j)+1/3|\ge(1+|k(j)|)/3$ since $k(j)$ is integral. Thus, in Claim~\ref{cl:grid-longitude} the error term divided by the main term is $O(P(1+|k(j)|)/H)=O(PH^{-1/10})$ for $j\in\mathcal I$, which gives the first display.
		\end{claimproof}
		\begin{proofclaim}\label{cl:work-slope-error}$|D_*'(v)-(r_1-r_2)'(v_{k(j)})|=o(WHh^3(1+|k(j)|))$.\end{proofclaim}
		\begin{claimproof}
			For $|k(j)|\le H^{1/8}$ the mean value theorem gives $v'$ between $\vartheta_+$ and $\vartheta_-$ with
			\[
			(D_*-r_1+r_2)'(v')=((D_*-r_1+r_2)(\vartheta_+)-(D_*-r_1+r_2)(\vartheta_-))/(\vartheta_+-\vartheta_-).
			\]
			By Claim~\ref{cl:ray-probe-sum} at $\sigma=\pm1$, where the terms $W(\beta-\alpha\ell)$ cancel in the difference, by $\|(D_*-r_1+r_2)''\|_\infty\le PH^{-2}$ from Claim~\ref{cl:ray-interpolation}, and by~\eqref{eq:ray-width},
			\begin{equation}\label{eq:work-probe}
				\begin{aligned}
					|(D_*-r_1+r_2)'(v)|&\le\frac{2W\xi\,2^{O(b)}+PH^{-4}(1+|k(j)|)}{|\vartheta_+-\vartheta_-|}+PH^{-2}|v-v'|\\
					&\le CWHh^3\xi\,2^{O(b)}/\gamma+PH^{-3}(1+\gamma+|k(j)|).
				\end{aligned}
			\end{equation}
			For $H^{1/8}<|k(j)|\le H^{9/10}$, Claim~\ref{cl:ray-interpolation} and $W\asymp H^{-3}h^{-2}$ (bounds on $W$ following~\eqref{eq:return-launch}) give
			\[
			\frac{|(D_*-r_1+r_2)'(v)|}{WHh^3|k(j)|}
			\le\frac{PH^{-2}}{WHh^3|k(j)|}\le\frac{P}{hH^{1/8}}=o(1).
			\]
			By~\eqref{eq:radial-difference} and~\eqref{eq:conjunction-comparison},
			$|(r_1-r_2)'(v)-(r_1-r_2)'(v_{k(j)})|\le Pd|v-v_{k(j)}|\le PH^{-3}$.
			For $|k(j)|\le H^{1/8}$ divide~\eqref{eq:work-probe} by $WHh^3(1+|k(j)|)$:
			\[
			\frac{|(D_*-r_1+r_2)'(v)|}{WHh^3(1+|k(j)|)}
			\le C\xi\,2^{O(b)}/\gamma+
			\frac{PH^{-3}(1+\gamma+|k(j)|)}{WHh^3(1+|k(j)|)}=o(1),
			\]
			since $W\asymp H^{-3}h^{-2}$ (bounds on $W$ following~\eqref{eq:return-launch}) and $(1+\gamma)/(Hh)\le P/H$. In both ranges, $PH^{-3}=o(WHh^3)$, so
			\[
			\begin{aligned}
				|D_*'(v)-(r_1-r_2)'(v_{k(j)})|
				&\le |(D_*-r_1+r_2)'(v)|+PH^{-3}\\
				&=o\big(WHh^3(1+|k(j)|)\big).
			\end{aligned}\qedhere
			\]
		\end{claimproof}
		Fix $1\le i\le4m+1$ and let $j=(2H+1)\ell_i+2k_i\in\mathcal S$.
		\begin{proofclaim}\label{cl:selected-leading-work}$|J_j u_i|/A=9/(\pi\sqrt2)+o(1)$.\end{proofclaim}
		\begin{claimproof}
			Since $k(j)=k_i$, Claim~\ref{cl:return-clock} gives $|k(j)+1/3|\asymp\gamma\le2^{O(b)}$. Claims~\ref{cl:ray-probe-sum} and~\ref{cl:orb-read} give $\max_\sigma|z^\sigma|\le2^{O(b)}+P/H$, and $|u_i|\le2^{O(b)}$.
			By~\eqref{eq:inner-log-slope}, $|s_2D_j|\le2W\xi|u_i|\le W\xi 2^{O(b)}=o(WHh^3\gamma)$. By Claim~\ref{cl:return-clock}, $|k_i+1/3|/\gamma=1+O(2^{-21n}+\gamma^{-1})$. Claims~\ref{cl:reference-work-slope} and~\ref{cl:work-slope-error} give
			\[
			\frac{|D_*'(v)-s_2D_j|}{WHh^3\gamma}=18/\pi+o(1).
			\]
			By Claim~\ref{cl:inner-geometry} and $w_1>0>w_2$,
			\[
			(hw_1,hw_2,h\|U\|,\rho_1/h^2)=(1,-1,2\sqrt2,1)+o(1).
			\]
			Substituting~\eqref{eq:projected-velocity} and~\eqref{eq:work-projection} in the definition of $J_j$, with $D_j=W\xi u_i$ and $A=\mu Hh\gamma/\xi$, gives
			\begin{equation}
				\frac{|J_j u_i|}{A}
				=\frac{\widetilde m_2}{\mu}\,
				\frac{2|w_1w_2|}{(w_1-w_2)\|U\|}\,
				\frac{h^2}{\rho_1}\,
				\frac{|D_*'(v)-s_2D_j|}{WHh^3\gamma}
				=\frac{1}{2\sqrt2}\frac{18}{\pi}+o(1).\qedhere
			\end{equation}
		\end{claimproof}
		\begin{proofclaim}\label{cl:other-leading-work}$\sum_{j\in\mathcal I\setminus\mathcal S}|J_j|=o(A)$.\end{proofclaim}
		\begin{claimproof}
			For $j\in\mathcal I\setminus\mathcal S$, apply~\eqref{eq:projected-velocity}, \eqref{eq:work-projection}, \eqref{eq:inner-log-slope}, Claim~\ref{cl:inner-geometry} and the upper bounds in Claims~\ref{cl:reference-work-slope} and~\ref{cl:work-slope-error}. Then
			\[
			|J_j|\le\frac{C\mu}{h^2|D_j|}\bigl(WHh^3(1+|k(j)|)+|D_j|\bigr).
			\]
			By \eqref{eq:offset-count}, $|\mathcal I|\le(B+1)(2\lfloor H^{9/10}\rfloor+1)$. Divide by $A=\mu Hh\gamma/\xi$ and use Claim~\ref{cl:sum-inner-gaps}:
			\begin{equation}
				\frac{1}{A}\sum_{j\in\mathcal I\setminus\mathcal S}|J_j|
				\le \frac{\xi}{\gamma}\,2^{O(b)}(1+\log H)+\frac{C\xi|\mathcal I|}{Hh^3\gamma}
				=o(1).
			\end{equation}
			The first term tends to zero by \eqref{eq:scale-decay}. The second is at most $H^{-1/10+o(1)}$ by $|\mathcal I|\le(B+1)(2H^{9/10}+1)$, $B\le2^{b+1}$ and $h^{-3}\le\xi^{-6}$.
		\end{claimproof}
		
		\begin{proofclaim}\label{cl:selected-work-error}$|\Delta E_{(2H+1)\ell_i+2k_i}-J_{(2H+1)\ell_i+2k_i}|=o(A/|u_i|)\quad(1\le i\le4m+1)$.\end{proofclaim}
		\begin{claimproof}
			For $j=(2H+1)\ell_i+2k_i$, $D_j=W\xi u_i$ and~\eqref{eq:mass-gap-ratio} give
			\begin{equation*}
				\begin{aligned}
					\frac{(1+\log H)\mu^2h^2/D_j^2}{A/|u_i|}
					&=\frac{(1+\log H)\mu h}{HW^2\xi\gamma |u_i|}
					\le\frac{(1+\log H)\xi}{\gamma^2 |u_i|}.
				\end{aligned}
			\end{equation*}
			By~\eqref{eq:prefix-hypothesis} and the proof of Claim~\ref{cl:selected-leading-work}, $2^{-12n-1}\le|u_i|\le2^{O(b)}$. Also $M\asymp\mu$. Divide Lemma~\ref{cl:passage-increment-error} by $A/|u_i|$ and use Claim~\ref{cl:selected-leading-work}:
			\begin{equation}
				\frac{|\Delta E_j-J_j|}{A/|u_i|}\le PH^{-2}+P/H+2^{31}(1+\log H)\xi\,2^{12n}=o(1)
			\end{equation}
			by~\eqref{eq:scale-decay}.
		\end{claimproof}
		\begin{proofclaim}\label{cl:unselected-work-error}$\sum_{j\in\mathcal I\setminus\mathcal S}|\Delta E_j-J_j|=o(A)$.\end{proofclaim}
		\begin{claimproof}
			For $j\in\mathcal I\setminus\mathcal S$, \eqref{eq:prefix-hypothesis} gives $W/|D_j|\le2^{20}$. Thus, Claim~\ref{cl:sum-inner-gaps} bounds $\sum_{j\in\mathcal I\setminus\mathcal S}(W/D_j)^2$ by $2^{5b+26}(1+\log H)$.
			By~\eqref{eq:mass-gap-ratio}, $\mu h/(HW^2)\le\xi^2/\gamma$. Hence,
			\[
			\frac{(1+\log H)\mu^2h^2}{A}\sum_{j\in\mathcal I\setminus\mathcal S}D_j^{-2}
			\le\frac{\mu h\xi}{HW^2\gamma}\,2^{5b+26}(1+\log H)^2
			\le\frac{\xi^3}{\gamma^2}\,2^{5b+26}(1+\log H)^2=o(1)
			\]
			by~\eqref{eq:scale-decay}. The terms $PH^{-2}|J_j|$ and $PM$ in Lemma~\ref{cl:passage-increment-error} satisfy
			\begin{equation}
				\frac{PH^{-2}}A\sum_{j\in\mathcal I\setminus\mathcal S}|J_j|+\frac{PM|\mathcal I|}{A}
				\le PH^{-2}o(1)+H^{-1/10+o(1)}=o(1)
			\end{equation}
			by Claim~\ref{cl:other-leading-work}, \eqref{eq:offset-count} and $M\asymp\mu$.
		\end{claimproof}
		At $j_*$, Claims~\ref{cl:selected-leading-work} and~\ref{cl:selected-work-error} give $|\Delta E_{j_*}u_{4m+1}|/A=9/(\pi\sqrt2)+o(1)$.
		For $1\le i\le4m$, $|u_i|>1/3$ by~\eqref{eq:energy-gap-hyp}. By Claims~\ref{cl:other-leading-work} and~\ref{cl:unselected-work-error},
		\[
		\sum_{j\in\mathcal I\setminus\mathcal S}|\Delta E_j|\le
		\sum_{j\in\mathcal I\setminus\mathcal S}\big(|J_j|+|\Delta E_j-J_j|\big)=o(A).
		\]
		Applying Claims~\ref{cl:selected-leading-work} and~\ref{cl:selected-work-error} at the $4m$ indices of $\mathcal S\setminus\{j_*\}$ gives
		\begin{equation}
			\frac{1}{mA}\sum_{j\in\mathcal I\setminus\{j_*\}}|\Delta E_j|
			\le12\left(\frac9{\pi\sqrt2}+o(1)\right)+o(1)<25.
		\end{equation}
	\end{proof}
	\subsection[Proof of Lemma~\ref*{cl:orb-phase}]{Proof of Lemma~\ref{cl:orb-phase}}\label{app:prograde-phase}
	Assume $a_{(2H+1)B+1}<\infty$ and~\eqref{eq:prefix-hypothesis} for $0\le j\le(2H+1)B$. Equation~\eqref{eq:observation-margin} gives 
	\[
	0<t_0<a_{(2H+1)B+1}.
	\]
	Fix $t\in[0,t_0]$.
	\begin{claim}\label{cl:prograde-phase-domain}$(E(t),X_1(t)\times\dot X_1(t))\in(-\infty,-1/8]\times[h/8,\infty)$.\end{claim}
	\begin{claimproof}
		Define $\kappa=1+H^{-6}$. By~\eqref{eq:prefix-state} and $0\le1-\kappa^{-1/2}\le H^{-6}$,
		\begin{equation}\label{eq:prograde-normalized-state}
			\left\|(X_1,\dot X_1/\sqrt\kappa)-(y_1,\dot y_1)\right\|
			\le PH^{-2}+H^{-6}\|\dot X_1\|\le PH^{-2}<2^{-27}h^6 .
		\end{equation}
		By~\eqref{eq:prograde-normalized-state} and Lemma~\ref{lm:state-segment}, the state $(X_1,\dot X_1/\sqrt\kappa)$ satisfies~\eqref{eq:segment-outer}; in particular it has $a\le4$ and $|X_1\times\dot X_1|/\sqrt\kappa\ge h/8$. Since $t\in\operatorname{dom}\psi_X$, $X_1\times\dot X_1>0$. Thus,
		\begin{equation}\label{eq:prograde-energy-domain}
			\big(E(t),X_1(t)\times\dot X_1(t)\big)
			=\left(-\frac{\kappa}{2a},\sqrt\kappa\big(X_1(t)\times\dot X_1(t)/\sqrt\kappa\big)\right)
			\in(-\infty,-1/8]\times[h/8,\infty).\qedhere
		\end{equation}
	\end{claimproof}
	By Claim~\ref{cl:prograde-phase-domain}, $F(X_1(t),\dot X_1(t))$ of~\eqref{eq:phase-from-ray} is defined for $t\in[0,t_0]$. With $\arg X_1(t)$ continuous in $t$, define
	\begin{equation}\label{eq:prograde-phase-displacement}
		Z=F(X_1(t_0),\dot X_1(t_0))-F(X_1(0),\dot X_1(0))-t_0\nu(E(0)).
	\end{equation}
	For $j\in\mathbb Z$ with $|k(j)|>H^{9/10}$ define $s=t-\tau_j^0$ and $d_{\min}=\min\{2^{-18}WH^{9/5},dh^4/2000\}$. By the bounds on $d$ and $W$ following~\eqref{eq:return-launch}, $d_{\min}^{-1}\le PH^{6/5}$.
	\begin{claim}\label{cl:far-clearance}$\|y_1(t)-y_2(t)\|\ge (d_{\min}+|s|)/P\quad(t\in I_j(y))$.\end{claim}
	\begin{claimproof}
		By Claim~\ref{cl:orb-grid} and~\eqref{eq:radial-difference}, $d_{\min}\le(r_1-r_2)(v_{k(j)})\le2d\sup r_1\sup r_2\le P/H$. The states $(y_i,\dot y_i)$ satisfy~\eqref{eq:segment-entry} and $L_1^0>0>L_2^0$. Since $\psi_y$ changes by at most $\pi$ between $\tau_j^0$ and $t\in I_j(y)$, $|s|\le \pi/\inf\dot\psi_y\le P$. Claim~\ref{cl:passage-clearance} with $Y_i(s)=y_i(\tau_j^0+s)$ and $D=(r_1-r_2)(v_{k(j)})$ then gives
		\begin{equation}\label{eq:far-clearance-time}
			\|y_1(t)-y_2(t)\|\ge\frac{\min(1,d_{\min}+|s|)}{P}
			\ge\frac{d_{\min}+|s|}{P(1+d_{\min}+|s|)}\ge\frac{d_{\min}+|s|}{P}.\qedhere
		\end{equation}
	\end{claimproof}
	For $r\in\{2,3\}$, integrating Claim~\ref{cl:far-clearance} gives
	\begin{equation}\label{eq:far-moment}
		\int_{I_j(y)}\|y_1-y_2\|^{-r}\,dt
		\le P\int_{\mathbb R}(d_{\min}+|s|)^{-r}\,ds
		=\frac{2P}{r-1}\,d_{\min}^{1-r}.
	\end{equation}
	For $i=1,2$, define $E_i(t)=\mathcal E_{1+\widetilde m_i}(X_i(t),\dot X_i(t))$, so $E_1=E$. Equation~\eqref{eq:relative-force} gives
	\begin{subequations}\label{eq:retrograde-force}
		\begin{equation}
			\ddot X_i+(1+\widetilde m_i)g(X_i)=\widetilde m_{3-i}\big((-1)^i g(X_1-X_2)-g(X_{3-i})\big).
		\end{equation}
		Differentiating~\eqref{eq:kepler-specific-energy} gives
		\begin{equation}
			\dot E_i=\dot X_i\cdot\big(\ddot X_i+(1+\widetilde m_i)g(X_i)\big).
		\end{equation}
	\end{subequations}
	By~\eqref{eq:offset-count}, each value of $k(j)$ occurs for at most $B+1$ indices $j$. Apply~\eqref{eq:prefix-hypothesis} separately for $|k(j)|\le2^{2b}$ and for $|k(j)|>2^{2b}$; for $j\in\mathcal S$, $|k(j)|\le2^{2b}$ by Claim~\ref{cl:return-clock}. Thus,
	\begin{equation}\label{eq:retro-weight}\begin{aligned}
			\sum_{\substack{0\le j\le (2H+1)B\\v_{k(j)}\in\mathcal N}}\frac{1+|k(j)|}{|D_j|}
			&\le (B+1)\left[\frac{2^{O(b)}}{W\xi 2^{-12n}}+\frac{2^{22}}W\sum_{k=1}^H\frac1k\right]\le PH^3 .
	\end{aligned}\end{equation}
	\begin{technicallemma}\label{lm:energy-moments}
		Suppose $a_{(2H+1)B+1}<\infty$ and~\eqref{eq:prefix-hypothesis} holds for $0\le j\le(2H+1)B$. For $i=1,2$ and $p=1,2$,
		\[
		\int_0^{t_0}|E_i(t)-E_i(0)|^p\,dt\le P\widetilde m_{3-i}^{\,p}H^{p+1}.
		\]
	\end{technicallemma}
	\begin{proof}
		Fix $i\in\{1,2\}$. All sums over $j$ below run from $0$ to $(2H+1)B$. For each $j$ let $U,n_\perp,v$ be given by~\eqref{eq:passage-data} from $a_j$, and let $\rho_i,w_i,s_i$ be as before~\eqref{eq:work-projection}.
		\begin{proofclaim}\label{cl:work-projection-sum}$\displaystyle\sum_j\frac{|\dot Y_i(0)\cdot n_\perp|}{|D_j|\,\|U\|\,\|n_\perp\|^2}\le PH$.\end{proofclaim}
		\begin{claimproof}
			Suppose $v_{k(j)}\in\mathcal N$. Differentiating~\eqref{eq:radial-difference} and using Claims~\ref{cl:arc-radius} and~\ref{cl:near-lift} gives
			\[
			|(r_1-r_2)'(v_{k(j)})|\le Pd|v_{k(j)}-\pi/2|\le P(1+|k(j)|)/H^2.
			\]
			Claim~\ref{cl:ray-interpolation} and~\eqref{eq:conjunction-comparison} give
			\[
			|D_*'(v)|\le PH^{-2}+\|(r_1-r_2)''\|_\infty|v-v_{k(j)}|+|(r_1-r_2)'(v_{k(j)})|\le P(1+|k(j)|)/H^2,
			\]
			since~\eqref{eq:radial-difference} gives $\|(r_1-r_2)''\|_\infty\le Pd$. By~\eqref{eq:unit-conic} and~\eqref{eq:segment-entry}, $|s_2|\le e/(1-e)\le20/h^2$ for the eccentricity $e$ of $(Y_2(0),\dot Y_2(0))$. As
			\[
			(w_1-w_2)\|U\|\ge(|w_1|+|w_2|)^2\ge4|w_1w_2|,
			\]
			equations~\eqref{eq:projected-velocity} and~\eqref{eq:work-projection} bound the $j$th term of the sum by
			\[
			\frac{|D_*'(v)|+|s_2D_j|}{4\rho_1|D_j|}\le P\left(1+\frac{1+|k(j)|}{H^2|D_j|}\right).
			\]
			For $v_{k(j)}\notin\mathcal N$, \eqref{eq:prefix-hypothesis} gives $|D_j|\ge dh^4/5000$. As $U\cdot n_\perp=0$, $2\dot Y_i(0)\cdot n_\perp=(\dot Y_1(0)+\dot Y_2(0))\cdot n_\perp$. By Claim~\ref{cl:reference-velocity}, \eqref{eq:conjunction-comparison} and~\eqref{eq:passage-transverse},
			\begin{equation}\label{eq:work-outer-projection}
				\frac{|\dot Y_i(0)\cdot n_\perp|}{|D_j|\,\|U\|\,\|n_\perp\|^2}
				\le\frac{3dh+PH^{-2}}{2|D_j|\,|n(v)\times U|}\le P .
			\end{equation}
			Adding~\eqref{eq:work-outer-projection} for $v_{k(j)}\notin\mathcal N$ to the bound for $v_{k(j)}\in\mathcal N$ and using~\eqref{eq:retro-weight}, the sum is at most
			\begin{equation}\label{eq:work-all-projections}
				P((2H+1)B+1)+\frac{P}{H^2}
				\sum_{j:\,v_{k(j)}\in\mathcal N}\frac{1+|k(j)|}{|D_j|}
				\le PH+PH^{-2}H^3\le PH .\qedhere
			\end{equation}
		\end{claimproof}
		\begin{proofclaim}\label{cl:energy-endpoint-sum}$\displaystyle\sum_j|E_i(a_{j+1})-E_i(a_j)|\le P\widetilde m_{3-i}H$.\end{proofclaim}
		\begin{claimproof}
			The function $f=\mathcal E_1$ satisfies~\eqref{eq:invariant-bounds}: it is constant along $\phi_t$, and $Df=(g(x),v)$, $D^2f=\operatorname{diag}(Dg(x),I_2)$ are bounded by $P$ on the states of~\eqref{eq:segment-outer}. Apply~\eqref{eq:mutual-force-integral} with this $f$, where $\nabla_vf(Y_i(0),\dot Y_i(0))=\dot Y_i(0)$. By~\eqref{eq:retrograde-force}, $E_i(a_{j+1})-E_i(a_j)$ is $(-1)^i\widetilde m_{3-i}$ times the integral in~\eqref{eq:mutual-force-integral} plus the integral of $-\widetilde m_{3-i}\dot X_i\cdot g(X_{3-i})$, whose integrand has absolute value $\le P\widetilde m_{3-i}$. Since $|\log|D_j||\le P$, Claim~\ref{cl:work-projection-sum} and~\eqref{eq:prefix-gap-sum} give
			\begin{equation}
				\frac{1}{\widetilde m_{3-i}}\sum_j|E_i(a_{j+1})-E_i(a_j)|\le PH+P\sum_j(1+M/D_j^2)\le P(H+MH^6)\le PH .\qedhere
			\end{equation}
		\end{claimproof}
		By~\eqref{eq:observation-margin}, $t_0<a_{(2H+1)B+1}$. Claim~\ref{cl:first-opposition} and~\eqref{eq:retrograde-force} give $\sup_{0\le t\le a_0}|E_i(t)-E_i(0)|\le P\widetilde m_{3-i}$. For $t\in I_j(X)$ use $a=a_j$ if $t\le\tau_j$ and $a=a_{j+1}$ otherwise. Claim~\ref{cl:half-energy} at $\kappa=1+\widetilde m_i$ and Claim~\ref{cl:energy-endpoint-sum} give
		\begin{align}
			\frac{|E_i(t)-E_i(0)|}{\widetilde m_{3-i}}
			&\le\frac{|E_i(t)-E_i(a)|+|E_i(a_0)-E_i(0)|
				+\sum_{k:\,0\le k,\ a_{k+1}\le a}|E_i(a_{k+1})-E_i(a_k)|}{\widetilde m_{3-i}}\notag\\
			&\le P\big(H+(|D_j|+|t-\tau_j|)^{-1}\big).\label{eq:energy-within-passage}
		\end{align}
		Square~\eqref{eq:energy-within-passage} using $(x+y)^2\le2x^2+2y^2$. As $t_0\le PH$ by Lemma~\ref{lm:independent-clocks} and $B\le2^{b+1}$, \eqref{eq:prefix-gap-sum} gives
		\begin{align}
			\frac{1}{\widetilde m_{3-i}^{\,2}}\int_0^{t_0}|E_i(t)-E_i(0)|^2\,dt
			&\le P\left(t_0 H^2+\sum_j\int_{\mathbb R}\frac{ds}{(|D_j|+|s|)^2}\right)\notag\\
			&=P\left(t_0H^2+2\sum_j|D_j|^{-1}\right)\le PH^3.\label{eq:energy-second-moment}
		\end{align}
		By Cauchy--Schwarz and $t_0\le PH$,
		\begin{equation}\label{eq:energy-first-moment}
			\int_0^{t_0}|E_i(t)-E_i(0)|\,dt
			\le\left(t_0\int_0^{t_0}|E_i(t)-E_i(0)|^2\,dt\right)^{1/2}\le P\widetilde m_{3-i}H^2.\qedhere
		\end{equation}
	\end{proof}
	\begin{technicallemma}\label{lm:phase-taylor-integral}
		Under the hypotheses of Lemma~\ref{lm:energy-moments},
		\begin{equation}\label{eq:orb-phase-integral}
			\left|Z-\int_0^{t_0}h_X(t;t_0-t)\,dt\right|\le PH^{-7}.
		\end{equation}
	\end{technicallemma}
	\begin{proof}
		By~\eqref{eq:retrograde-force} for $i=1$,
		\begin{equation*}
			\dot E=-\widetilde m_2\dot X_1\cdot\bigl(g(X_1-X_2)+g(X_2)\bigr).
		\end{equation*}
		Along solutions of $\ddot z=-(1+H^{-6})g(z)$, $F$ has derivative $\nu(E)$ by~\eqref{eq:kepler-parameter-rate}. Hence, for $F(t)=F(X_1(t),\dot X_1(t))$, the chain rule and~\eqref{eq:retrograde-force} give
		\begin{equation*}
			\dot F=\nu(E)-\widetilde m_2\nabla_vF\cdot\bigl(g(X_1-X_2)+g(X_2)\bigr).
		\end{equation*}
		By Claim~\ref{cl:prograde-phase-domain}, $E(t),E(0)\le-1/8$, and
		\begin{equation}\label{eq:phase-frequency-curvature}
			\sup_{e\le-1/8}|\nu''(e)|
			=\sup_{e\le-1/8}\frac{3}{(1+H^{-6})\sqrt{-2e}}\le6.
		\end{equation}
		Integrating the derivative of $(t_0-t)(E(t)-E(0))$ gives
		\begin{equation}\label{eq:energy-weight-boundary}
			\int_0^{t_0}\big((t_0-t)\dot E(t)-(E(t)-E(0))\big)\,dt
			=[(t_0-t)(E(t)-E(0))]_0^{t_0}=0 .
		\end{equation}
		By~\eqref{eq:reference-integrand}, $h_X(t;w)=\dot F(t)-\nu(E(t))+w\nu'(E(0))\dot E(t)$. Equations~\eqref{eq:energy-weight-boundary},~\eqref{eq:phase-frequency-curvature} and~\eqref{eq:prograde-phase-displacement} give
		\begin{align*}
			\left|Z-\int_0^{t_0}h_X(t;t_0-t)\,dt\right|
			&=\left|\int_0^{t_0}\big[\nu(E(t))-\nu(E(0))-\nu'(E(0))(E(t)-E(0))\big]\,dt\right|\\
			&\le 3\int_0^{t_0}|E(t)-E(0)|^2\,dt\le P\widetilde m_2^{\,2} H^3\le PH^{-7}
		\end{align*}
		by Lemma~\ref{lm:energy-moments} for $i=1$ and $p=2$.
	\end{proof}
	\begin{technicallemma}\label{cl:far-phase-error}
		Under the hypotheses of Lemma~\ref{cl:orb-work},
		\[
		\left|\sum_{\substack{j\in\mathbb Z\\|k(j)|>H^{9/10}}}
		\int_{I_j(X)\cap[0,t_0]}h_X(t;t_0-t)\,dt-Z_{\rm far}\right|\le PH^{-18/5}.
		\]
	\end{technicallemma}
	\begin{proof}
		Define
		\[
		\mathcal C=\{J:\exists j\in\mathbb Z,\ |k(j)|>H^{9/10},\ J=[0,t_0]\cap I_j(X)\cap I_j(y),\ |J|>0\}.
		\]
		By~\eqref{eq:passage-overlap}, the interiors of the intervals $J\in\mathcal C$ are pairwise disjoint and each $J\in\mathcal C$ determines its $j$. On $J$ let $s=t-\tau_j^0$. For any expression $A$ on the two paths use $[A(z)]_y^X=A(X)-A(y)$. Equation~\eqref{eq:prefix-state} and Claim~\ref{cl:far-clearance} give
		\[
		\|(X_1-X_2)-(y_1-y_2)\|\le PH^{-2}\le\|y_1-y_2\|/2 .
		\]
		Let $U\triangle V=(U\setminus V)\cup(V\setminus U)$. For $j\in\mathbb Z$ and $t\in[0,t_0]\cap(I_j(X)\triangle I_j(y))$, one of the two numbers \mbox{$b\in\{(2j-1)\pi,(2j+1)\pi\}$} lies between $\psi_X(t)$ and $\psi_y(t)$. Hence,
		\[
		|\psi_y(t)-b|\le|\psi_y(t)-\psi_X(t)|\le PH^{-2}.
		\]
		Fix $z\in\{X,y\}$. Claim~\ref{cl:lifted-chord} and~\eqref{eq:prefix-state} give $\sup_{[0,t_0]}|\psi_X-\psi_y|\le PH^{-2}=o(h)$. Claim~\ref{cl:full-passages} therefore gives $-2\pi<\psi_z(0)<-\pi$ and
		\begin{equation}\label{eq:far-terminal-index}
			|\psi_z(t_0)-2\pi(2H+1)B|\le PH^{-2}<\pi .
		\end{equation}
		Since $\psi_z$ increases, $I_j(z)\cap[0,t_0]\ne\varnothing$ requires $-1\le j\le(2H+1)B$.
		\begin{proofclaim}\label{cl:far-endpoints}$\sum_{|k(j)|>H^{9/10}}\int_{[0,t_0]\cap(I_j(X)\triangle I_j(y))}|h_z(t;t_0-t)|\,dt\le PH^{-5}$.\end{proofclaim}
		\begin{claimproof}
			For each $j$ and each $b\in\{(2j-1)\pi,(2j+1)\pi\}$, since $\dot\psi_y\ge h/4$ (proof of Claim~\ref{cl:first-opposition}),
			\[
			|\{t\in[0,t_0]:|\psi_y(t)-b|\le PH^{-2}\}|\le\frac{2PH^{-2}}{\inf_{t\in\mathbb R}\dot\psi_y(t)}\le PH^{-2}.
			\]
			On the symmetric difference, $|\psi_z-b|\le2PH^{-2}<\pi/2$ and $\min_i\|z_i\|\ge h^2/3-PH^{-2}\ge h^2/4$ by~\eqref{eq:prefix-state} and $\|y_i\|>h^2/3$ from the proof of Claim~\ref{cl:orb-grid}. Since $b$ is an odd multiple of $\pi$,
			\begin{equation*}
				\|z_1-z_2\|^2=(\|z_1\|-\|z_2\|)^2+4\|z_1\|\|z_2\|\cos^2((\psi_z-b)/2)\ge2(h^2/4)^2.
			\end{equation*}
			Equation~\eqref{eq:reference-integrand} and Claim~\ref{cl:phase-differential} give
			\begin{equation*}
				|h_z(t;t_0-t)|\le P\widetilde m_2(1+t_0)\big(\|z_1-z_2\|^{-2}+\|z_2\|^{-2}\big)\le PH\mu .
			\end{equation*}
			Summing over the at most $2((2H+1)B+2)$ pairs $(j,b)$ gives
			\begin{equation}
				\sum_{|k(j)|>H^{9/10}}\int_{[0,t_0]\cap(I_j(X)\triangle I_j(y))}|h_z(t;t_0-t)|\,dt
				\le (PH)(PH^{-2})(PH\mu)\le PH^{-5}.\qedhere
			\end{equation}
		\end{claimproof}
		\begin{proofclaim}\label{cl:unweighted-far}$\sum_{J\in\mathcal C}\int_J|h_X(t;0)-h_y(t;0)|\,dt\le PH^{-18/5}$.\end{proofclaim}
		\begin{claimproof}
			Fix $J\in\mathcal C$. By~\eqref{eq:prefix-state} and~\eqref{eq:gravity-difference},
			\[
			\|g(X_1-X_2)-g(y_1-y_2)\|\le 16PH^{-2}/\|y_1-y_2\|^3 .
			\]
			The states $(X_1,\dot X_1/\sqrt{1+\widetilde m_1})$ and $(y_1,\dot y_1/\sqrt{1+\widetilde m_1})$ are within $PH^{-2}+H^{-6}\|\dot y_1\|<2^{-27}h^6$ of $(y_1,\dot y_1)$. By Lemma~\ref{lm:state-segment}, the hypotheses of Claim~\ref{cl:phase-differential} hold on the segment from $(y_1,\dot y_1)$ to $(X_1,\dot X_1)$, and that claim gives
			\begin{equation*}
				\|\nabla_vF(X_1,\dot X_1)-\nabla_vF(y_1,\dot y_1)\|\le PH^{-2}.
			\end{equation*}
			Together with the bound on $g(X_1-X_2)-g(y_1-y_2)$, the bound $\|g(X_2)-g(y_2)\|\le PH^{-2}$ from~\eqref{eq:gravity-difference}, $\|\nabla_vF\|\le P$ and Claim~\ref{cl:far-clearance}, this gives
			\begin{equation}
				\big|[\nabla_v F(z_1,\dot z_1)\cdot(g(z_1-z_2)+g(z_2))]_y^X\big|
				\le PH^{-2}\big(1+(d_{\min}+|s|)^{-2}+(d_{\min}+|s|)^{-3}\big).
			\end{equation}
			By~\eqref{eq:far-moment}, $|J|\le P$, $|\mathcal C|\le PH$ and $d_{\min}^{-1}\le PH^{6/5}$, the sum is at most
			\[
			P\mu H^{-1}(1+d_{\min}^{-2})\le PH^{-6}(1+H^{12/5})\le PH^{-18/5}.\qedhere
			\]
		\end{claimproof}
		For $z=X,y$, differentiation of $\|z_1-z_2\|^{-1}$ gives
		\begin{equation}\label{eq:mutual-work-identity}
			-\dot z_1\cdot g(z_1-z_2)=\tfrac12\frac{d}{dt}\|z_1-z_2\|^{-1}
			-\tfrac12(\dot z_1+\dot z_2)\cdot g(z_1-z_2).
		\end{equation}
		Define $Q(t)=\|X_1-X_2\|^{-1}-\|y_1-y_2\|^{-1}$ on $[0,t_0]$. Fix $[a,b']\in\mathcal C$ with index $j$. Since $k((2H+1)B)=0$, $j<(2H+1)B$, and~\eqref{eq:far-terminal-index} gives $b'<t_0$. At each nonzero endpoint $t\in\{a,b'\}$ one of $z=X,y$ satisfies $z_1(t)/\|z_1(t)\|=-z_2(t)/\|z_2(t)\|$. By~\eqref{eq:segment-entry} and~\eqref{eq:prefix-state},
		\begin{equation}\label{eq:far-opposition-clearance}
			\|z_1-z_2\|=\|z_1\|+\|z_2\|\ge 2(h^2/10-PH^{-2}),\quad
			\big|\|X_1-X_2\|-\|y_1-y_2\|\big|\le PH^{-2}.
		\end{equation}
		If $a=0$, Claim~\ref{cl:first-opposition} gives $\|X_1-X_2\|\ge1/P$ at $t=0$. Hence, at each $t\in\{a,b'\}$, \eqref{eq:prefix-state} gives
		\begin{equation}\label{eq:far-potential-endpoints}
			|Q(t)|=\frac{|\|y_1-y_2\|-\|X_1-X_2\||}{\|y_1-y_2\|\|X_1-X_2\|}\le PH^{-2}.
		\end{equation}
		\begin{proofclaim}\label{cl:weighted-potential}$\left|\int_a^{b'}(t_0-t)Q'(t)\,dt\right|\le PH^{-2}(t_0+d_{\min}^{-1})$.\end{proofclaim}
		\begin{claimproof}
			By the reverse triangle inequality, $|Q|\le PH^{-2}\|y_1-y_2\|^{-2}$ on $[a,b']$. Integrating $((t_0-t)Q)'=(t_0-t)Q'-Q$ over $[a,b']$ and using~\eqref{eq:far-potential-endpoints} and~\eqref{eq:far-moment} gives
			\begin{equation}
				\left|\int_a^{b'}(t_0-t)Q'(t)\,dt\right|
				\le t_0(|Q(a)|+|Q(b')|)+\int_a^{b'}|Q(t)|\,dt
				\le PH^{-2}(t_0+d_{\min}^{-1}).\qedhere
			\end{equation}
		\end{claimproof}
		\begin{proofclaim}\label{cl:weighted-velocities}$\int_a^{b'}|[(\dot z_1+\dot z_2)\cdot g(z_1-z_2)]_y^X|\,dt\le PH^{-2}(d_{\min}^{-1}+H^{-1}d_{\min}^{-2})$.\end{proofclaim}
		\begin{claimproof}
			For $s=t-\tau_j^0$ and $a\le t\le b'$, Claim~\ref{cl:reference-velocity} and $\ddot y_i=-g(y_i)$ give
			\[
			\|\dot y_1(t)+\dot y_2(t)\|\le3dh+|s|\sum_{i=1}^2\sup_{u\in\mathbb R}\|y_i(u)\|^{-2}\le P(H^{-1}+|s|).
			\]
			With~\eqref{eq:prefix-state}, \eqref{eq:gravity-difference} and Claim~\ref{cl:far-clearance}, this gives
			\begin{equation*}
				\big|[(\dot z_1+\dot z_2)\cdot g(z_1-z_2)]_y^X\big|
				\le PH^{-2}\left((d_{\min}+|s|)^{-2}+(H^{-1}+|s|)(d_{\min}+|s|)^{-3}\right).
			\end{equation*}
			The claim follows by integrating over $s$, with
			\begin{equation*}
				\int_0^\infty(d_{\min}+s)^{-2}\,ds=d_{\min}^{-1}.
			\end{equation*}
			Also,
			\begin{equation*}
				\int_0^\infty(H^{-1}+s)(d_{\min}+s)^{-3}\,ds=(H^{-1}d_{\min}^{-2}+d_{\min}^{-1})/2 .\qedhere
			\end{equation*}
		\end{claimproof}
		By~\eqref{eq:reference-integrand} and~\eqref{eq:mutual-work-identity}, on each $[a,b']\in\mathcal C$ the difference $h_X(t;t_0-t)-h_y(t;t_0-t)$ equals $h_X(t;0)-h_y(t;0)$ plus $\widetilde m_2\nu'(E(0))(t_0-t)$ times $\tfrac12Q'(t)-\tfrac12[(\dot z_1+\dot z_2)\cdot g(z_1-z_2)]_y^X-[\dot z_1\cdot g(z_2)]_y^X$. By Claim~\ref{cl:weighted-potential} and $|\mathcal C|,t_0\le PH$,
		\begin{equation*}
			\widetilde m_2\sum_{[a,b']\in\mathcal C}\left|\int_a^{b'}(t_0-t)Q'(t)\,dt\right|
			\le P\mu HH^{-2}(t_0+d_{\min}^{-1}).
		\end{equation*}
		By Claim~\ref{cl:weighted-velocities}, $|\mathcal C|,t_0\le PH$ and $d_{\min}^{-1}\le PH^{6/5}$,
		\begin{equation*}
			\begin{aligned}
				\mu\sum_{[a,b']\in\mathcal C}\int_a^{b'}(t_0-t)
				\left|[(\dot z_1+\dot z_2)\cdot g(z_1-z_2)]_y^X\right|\,dt
				&\le P\mu(d_{\min}^{-1}+H^{-1}d_{\min}^{-2})\\
				&\le P(H^{-19/5}+H^{-18/5}).
			\end{aligned}
		\end{equation*}
		By~\eqref{eq:prefix-state}, $\|\dot z_1\|\le P$, $\|z_2\|\ge h^2/4$ and~\eqref{eq:gravity-difference} applied to $g(z_2)$,
		\begin{equation*}
			\mu\sum_{[a,b']\in\mathcal C}\int_a^{b'}(t_0-t)
			\left|[\dot z_1\cdot g(z_2)]_y^X\right|\,dt
			\le P\mu H^2 H^{-2}.
		\end{equation*}
		Adding Claim~\ref{cl:unweighted-far} bounds $\sum_{[a,b']\in\mathcal C}\big|\int_a^{b'}\big(h_X(t;t_0-t)-h_y(t;t_0-t)\big)\,dt\big|$. The integrals of $h_X$ and of $h_y$ over $[0,t_0]\cap(I_j(X)\triangle I_j(y))$ are bounded by Claim~\ref{cl:far-endpoints} with $z=X$ and $z=y$. Since $|\nu'(E(0))|\le4$ by~\eqref{eq:terminal-energy}, the total is at most $P(H^{-18/5}+H^{-19/5}+H^{-5})\le PH^{-18/5}$.
	\end{proof}
	\begin{technicallemma}\label{cl:orb-phase}
		Under the hypotheses of Lemma~\ref{cl:orb-work}, $Z-Z_{\rm far}=\nu'(E(0))(t_0-\tau_{j_*})\Delta E_{j_*}\,(1+o(1))$.
	\end{technicallemma}
	\begin{proof}
		Fix $j\in\mathcal I$. By the hypotheses of Lemma~\ref{cl:orb-work}, $a_{j+1}<\infty$ and~\eqref{eq:prefix-hypothesis} holds for all $0\le j'\le j$, so, by Lemma~\ref{cl:orb-prefix} with $q=j$, Lemma~\ref{cl:orb-passage} applies on $[a_j,a_{j+1}]$.
		By~\eqref{eq:relative-force}, Claim~\ref{cl:passage-clearance} and~\eqref{eq:passage-state},
		\begin{equation}\label{eq:phase-work-pointwise}
			|\dot E(t)|\le P\mu(1+(|D_j|+|t-\tau_j|)^{-2})\quad(a_j\le t\le a_{j+1}).
		\end{equation}
		\begin{proofclaim}\label{cl:phase-weight}$\int_{a_j}^{a_{j+1}}|t-\tau_j|\,|\dot E(t)|\,dt\le P\mu(1+\log H)$.\end{proofclaim}
		\begin{claimproof}
			Multiply~\eqref{eq:phase-work-pointwise} by $|t-\tau_j|$ and integrate, using $a_{j+1}-a_j\le P$.
			\begin{equation}
				\int_{a_j}^{a_{j+1}} |t-\tau_j|\,|\dot E(t)|\,dt
				\le P\mu\left(1+2\int_0^P\frac{ds}{|D_j|+s}\right)
				\le P\mu(1+\log H)
			\end{equation}
			by $|D_j|\ge(PH^3)^{-1}$ from~\eqref{eq:passage-entry}.
		\end{claimproof}
		For $j=(2H+1)B$, integrating~\eqref{eq:phase-work-pointwise} gives $\int_{a_j}^{t_0}|\dot E|\,dt\le P\mu(1+1/|D_j|)\le PH^{-2}$ by~\eqref{eq:prefix-gap-sum}. With~\eqref{eq:observation-clock} and Claim~\ref{cl:phase-weight}, this gives
		\begin{equation}\label{eq:partial-phase}
			\left|\int_{a_j}^{t_0}(t_0-t)\dot E(t)\,dt\right|
			\le |t_0-\tau_j|PH^{-2}+P\mu(1+\log H)\le PH^{-4}.
		\end{equation}
		For $j\in\mathcal I$, let $(x,w)=(Y_1(0),\dot Y_1(0))$ for the $Y_1$ of $a_j$, and let $\nabla_w$ denote the gradient with respect to $w$ at fixed $x$. Let $v$ be the value of $\arg x$ with $|\vartheta-v|<\pi$ and $(w_r,L)=(w\cdot n(v),x\times w)$. Take $s$ between $0$ and $\vartheta-v$.
		\begin{proofclaim}\label{cl:phase-gradient-angle}$\|\nabla_wF(x,w)\|\le Ch^2|\vartheta-v|$.\end{proofclaim}
		\begin{claimproof}
			Let $a\in[1/2,2]$ be the semimajor axis of $Y_1$ in~\eqref{eq:segment-entry}. Since $r(v)=\|x\|\ge h^2/10$,
			\[
			0\le H^{-6}/r(v)\le10H^{-6}/h^2=o(1).
			\]
			Since $1/2\le a\le2$, $-1\le-1/(2a)\le-1/4$. Hence,
			\begin{equation}\label{eq:phase-local-energy}
				-2\le E=\mathcal E_{1+H^{-6}}(x,w)=-\frac{1}{2a}-\frac{H^{-6}}{r(v)}\le-1/4.
			\end{equation}
			Equation~\eqref{eq:orb-binet} with $\kappa=1+H^{-6}$ gives
			\[
			1/r(v+s)=(1+H^{-6})(1-\cos s)/L^2+\cos s/r(v)-(w_r/L)\sin s.
			\]
			By Claim~\ref{cl:inner-geometry}, $r(v)\asymp h^2$, $L\asymp h$, and $|w_r|\le C/h$. Claim~\ref{cl:grid-longitude} and~\eqref{eq:observation-clock} give 
			\[
			|\vartheta-v|\le PH^{-1/10}=o(1)
			\]
			by~\eqref{eq:conjunction-comparison}. For every $s$ between $0$ and $\vartheta-v$, \eqref{eq:orb-binet} gives
			\[
			\left|\frac{r(v)}{r(v+s)}-1\right|
			\le \left(1+\frac{(1+H^{-6})r(v)}{L^2}\right)\frac{s^2}{2}
			+\frac{r(v)|w_r|}{|L|}|s|\le C|s|<1/2 .
			\]
			Hence, $r(v+s)\le2r(v)$. Since $\|\nabla_w L\|=r(v)$, differentiation at fixed $x$ gives
			\begin{equation*}
				\|\nabla_w(1/r(v+s))\|
				\le 2(1+H^{-6}) r(v)|1-\cos s|/|L|^3+
				(|L|^{-1}+|w_r|r(v)/L^2)|\sin s|\le C|s|/h.
			\end{equation*}
			Hence, by the product rule,
			\begin{equation*}
				\|\nabla_w(r(v+s)^2/L)\|
				\le 2r(v+s)^3\|\nabla_w(1/r(v+s))\|/|L|+r(v+s)^2r(v)/L^2\le Ch^4.
			\end{equation*}
			In~\eqref{eq:phase-from-ray} the limits $\vartheta$ and $\arg x=v$ of the integral do not depend on $w$. By~\eqref{eq:phase-local-energy} and $\nu'(E)=-3\sqrt{-2E}/(1+H^{-6})$,
			\begin{equation*}
				\begin{aligned}
					\|\nabla_w F\|&\le |\vartheta-v|\sup_s
					\left(|\nu'(E)|\,\|w\|\,\frac{r(v+s)^2}{|L|}
					+|\nu(E)|\left\|\nabla_w\frac{r(v+s)^2}{L}\right\|\right)\\
					&\le |\vartheta-v|\big((C/h)Ch^3+C h^4\big)\le Ch^2|\vartheta-v| .
				\end{aligned}\qedhere
			\end{equation*}
		\end{claimproof}
		For $j\in\mathcal I$ set
		\[
		A_j=\mu h\|\nabla_vF(Y_1(0),\dot Y_1(0))\|/|D_j|.
		\]
		Let $J$ be any subinterval of $[a_j,a_{j+1}]$.
		\begin{proofclaim}\label{cl:inner-force-size}$\int_{|t-\tau_j|\le h^5}\|g(X_1-X_2)\|\,dt\le128h/|D_j|$.\end{proofclaim}
		\begin{claimproof}
			By~\eqref{eq:central-window} and Lemma~\ref{cl:orb-passage}, $\{t:|t-\tau_j|\le h^5\}\subset[a_j,a_{j+1}]$. Claim~\ref{cl:inner-geometry} gives $|n(v)\times(hU)|/(1+h\|U\|)=2/(1+2\sqrt2)+o(1)>1/2$. Apply Claim~\ref{cl:passage-line} with $(D,s,U)$ replaced by $(D_j,(t-\tau_j)/h,hU)$. By Claim~\ref{cl:passage-chord} and~\eqref{eq:passage-state},
			\[
			\|X_1(t)-X_2(t)\|\ge\tfrac14\|D_j n(v)+(t-\tau_j)U\|
			\ge\tfrac18\big(|D_j|+|t-\tau_j|/h\big).
			\]
			Since $\|g(z)\|=\|z\|^{-2}$, integration gives
			\begin{equation}
				\int_{|t-\tau_j|\le h^5}\|g(X_1-X_2)\|\,dt
				\le64\int_{\mathbb R}\frac{dt}{(|D_j|+|t-\tau_j|/h)^2}
				=\frac{128h}{|D_j|}.\qedhere
			\end{equation}
		\end{claimproof}
		\begin{proofclaim}\label{cl:inner-phase-integral}$\int_J |h_X(t;0)|\,dt\le CA_j+P\mu(1+\log H+M/D_j^2)$.\end{proofclaim}
		\begin{claimproof}
			On $|t-\tau_j|\le h^5$, Claim~\ref{cl:inner-force-size} gives
			\[
			\widetilde m_2\|\nabla_v F(Y_1(0),\dot Y_1(0))\|\int_{J\cap\{|t-\tau_j|\le h^5\}}\|g(X_1-X_2)\|\,dt\le CA_j.
			\]
			For $s=t-\tau_j$ with $|s|\le h^5$, Claim~\ref{cl:phase-differential} and~\eqref{eq:passage-state} bound $\|\nabla_v F(X_1,\dot X_1)-\nabla_v F(Y_1(0),\dot Y_1(0))\|$ by $P(M/|D_j|+|s|)$. Claim~\ref{cl:passage-clearance} and~\eqref{eq:passage-state} therefore give
			\begin{multline*}
				\widetilde m_2\!\int_{|t-\tau_j|\le h^5}\|\nabla_v F(X_1,\dot X_1)-\nabla_v F(Y_1(0),\dot Y_1(0))\|\,\|g(X_1-X_2)\|\,dt\\
				\le P\mu\int_{-h^5}^{h^5}\frac{M/|D_j|+|s|}{(|D_j|+|s|)^2}\,ds\le P\mu(1+\log H+M/D_j^2).
			\end{multline*}
			By Claim~\ref{cl:phase-differential}, Claim~\ref{cl:passage-clearance} and~\eqref{eq:passage-state}, $\|\nabla_v F(X_1,\dot X_1)\|+\|g(X_2)\|\le P$ on $J$, and 
			\[
			\|g(X_1-X_2)\|\le P
			\]
			there for $|t-\tau_j|>h^5$. Thus,
			\begin{equation}\label{eq:phase-outer-integrals}
				\begin{aligned}
					&\widetilde m_2\int_J\|\nabla_v F(X_1,\dot X_1)\|
					\big(\|g(X_2)\|+[|t-\tau_j|>h^5]\|g(X_1-X_2)\|\big)\,dt\\
					&\hspace{2em}\le P\mu |J|\le P\mu .
				\end{aligned}
			\end{equation}
			Since $h_X(t;0)=-\widetilde m_2\nabla_vF(X_1,\dot X_1)\cdot\big(g(X_1-X_2)+g(X_2)\big)$ by~\eqref{eq:reference-integrand}, adding the two bounds for $|t-\tau_j|\le h^5$ to~\eqref{eq:phase-outer-integrals} gives
			\[
			\int_J|h_X(t;0)|\,dt\le CA_j+P\mu(1+\log H+M/D_j^2).\qedhere
			\]
		\end{claimproof}
		By~\eqref{eq:prefix-gap-sum}, $P\mu\big(((2H+1)B+1)(1+\log H)+M\sum_{j\in\mathcal I}|D_j|^{-2}\big)\le PH^{-4}$.
		By~\eqref{eq:observation-clock},~\eqref{eq:conjunction-comparison} and Claim~\ref{cl:grid-longitude},
		\[
		|\vartheta-v|\le|\vartheta-v_0|+|v_0-v_{k(j)}|+|v_{k(j)}-v|
		\le C(1+|k(j)|)/(Hh^3)+PH^{-2}.
		\]
		By Claim~\ref{cl:phase-gradient-angle}, $A_j\le C\mu h^3|\vartheta-v|/|D_j|$. Since $h^3\le h$ and $Ph/H\le1$,
		\begin{equation}\label{eq:phase-passage-weight}
			A_j\le\frac{C\mu(1+|k(j)|)}{H|D_j|}+\frac{P\mu h}{H^2|D_j|}
			\le\frac{(C+1)\mu(1+|k(j)|)}{H|D_j|}.
		\end{equation}
		\begin{proofclaim}\label{cl:unselected-phase-sum}$\sum_{j\in\mathcal I\setminus\mathcal S}A_j\le HA$.\end{proofclaim}
		\begin{claimproof}
			Sum \eqref{eq:phase-passage-weight}, then use Claim~\ref{cl:sum-inner-gaps} and $1/18\le H^3Wh^2\le1$ to obtain
			\begin{equation}
				\frac1{HA}\sum_{j\in\mathcal I\setminus\mathcal S}A_j
				\le\frac{\mu\,2^{O(b)}(1+\log H)}{H^2WA}
				=\frac{\xi\,2^{O(b)}(1+\log H)}{H^3Wh\gamma}
				\le\frac{h\xi}{\gamma}\,2^{O(b)}(1+\log H)=o(1)
			\end{equation}
			by \eqref{eq:scale-decay}.
		\end{claimproof}
		For $j=(2H+1)\ell_i+2k_i\in\mathcal S$, $D_j=W\xi u_i$ and Claim~\ref{cl:return-clock} gives $1+|k_i|\le C\gamma$. By~\eqref{eq:phase-passage-weight},
		\begin{equation}\label{eq:phase-selected-weight}
			A_j\le\frac{C\mu\gamma}{HW\xi|u_i|}=\frac{CHA}{H^3Wh|u_i|}\le\frac{ChHA}{|u_i|}.
		\end{equation}
		For $i\le4m$, \eqref{eq:energy-gap-hyp} gives $|u_i|^{-1}<3$, so $\sum_{j\in\mathcal S\setminus\{j_*\}}A_j\le12CmhHA$.
		\begin{proofclaim}\label{cl:phase-error}$|Z-Z_{\rm far}-\nu'(E(0))(t_0-\tau_{j_*})\Delta E_{j_*}|\le Cm t_0 A+ChHA/|u_{4m+1}|+PH^{-18/5}$.\end{proofclaim}
		\begin{claimproof}
			By~\eqref{eq:return-cuts}, $a_{j_*+1}\le\tau_{j_*}+P<t_0$. For each $j\in\mathcal I$ with $j<(2H+1)B$, Claim~\ref{cl:phase-weight} gives
			\[
			\left|\int_{a_j}^{a_{j+1}}(t_0-t)\dot E(t)\,dt-(t_0-\tau_j)\Delta E_j\right|
			\le \int_{a_j}^{a_{j+1}}|t-\tau_j|\,|\dot E(t)|\,dt\le P\mu(1+\log H).
			\]
			By~\eqref{eq:orb-phase-integral}, $Z=\int_0^{t_0}h_X(t;t_0-t)\,dt+O(PH^{-7})$, and by~\eqref{eq:reference-integrand}, $h_X(t;t_0-t)=h_X(t;0)+\nu'(E(0))(t_0-t)\dot E(t)$. Split $[0,t_0]$ into the intervals $I_j(X)\cap[0,t_0]$, $-1\le j\le(2H+1)B$. For $j\in\mathcal I$ use Claim~\ref{cl:inner-phase-integral} for $h_X(t;0)$ and the display above for $(t_0-t)\dot E(t)$, with~\eqref{eq:partial-phase} for $j=(2H+1)B$. For $|k(j)|>H^{9/10}$ use Lemma~\ref{cl:far-phase-error}. This gives
			\begin{equation}
				\begin{aligned}
					&|Z-Z_{\rm far}-\nu'(E(0))(t_0-\tau_{j_*})\Delta E_{j_*}|\\
					&\le Ct_0\sum_{j\in\mathcal I\setminus\{j_*\}}|\Delta E_j|+C\sum_{j\in\mathcal I}A_j+PH^{-18/5}+PH^{-4}\\
					&\le Cm t_0 A+ChHA/|u_{4m+1}|+PH^{-18/5}+PH^{-4}.
				\end{aligned}
			\end{equation}
			The last line uses Lemma~\ref{cl:orb-work}, Claim~\ref{cl:unselected-phase-sum} and~\eqref{eq:phase-selected-weight}, with $H\le t_0$ by~\eqref{eq:return-cuts}. Since $H\ge1$, $H^{-4}\le H^{-18/5}$.
		\end{claimproof}
		By~\eqref{eq:terminal-energy},~\eqref{eq:return-cuts} and Lemma~\ref{cl:orb-work},
		\begin{equation}\label{eq:phase-final-work-size}
			\frac{|\nu'(E(0))(t_0-\tau_{j_*})\Delta E_{j_*}|\,|u_{4m+1}|}{t_0 A}
			\longrightarrow 3\cdot\frac12\cdot\frac9{\pi\sqrt2}>0 .
		\end{equation}
		By~\eqref{eq:return-launch},~\eqref{eq:energy-gap-hyp} and $n/\log_2H<1/(21s_b^2)$, $t_0A/|u_{4m+1}|=H^{1-4+o(1)}$. Divide Claim~\ref{cl:phase-error} by $|\nu'(E(0))(t_0-\tau_{j_*})\Delta E_{j_*}|$, which is $\asymp t_0A/|u_{4m+1}|$ by~\eqref{eq:phase-final-work-size}. Since $|u_{4m+1}|\le5\cdot2^{-7n}$, $m<2^n$ by Lemma~\ref{lm:word}, and $t_0\asymp HB$,
		\begin{equation}
			\left|\frac{Z-Z_{\rm far}}{\nu'(E(0))(t_0-\tau_{j_*})\Delta E_{j_*}}-1\right|
			\le C2^{-6n}+Ch/B+H^{-3/5+o(1)}=o(1).\qedhere
		\end{equation}
	\end{proof}
	
	\section[Proof of Lemma~\ref*{cl:orb-distance-linear}]{Proof of Lemma~\ref{cl:orb-distance-linear}}\label{app:correction}
	Subsections~\ref{app:integration}, \ref{app:clocks}, \ref{app:longitude}, and~\ref{app:distance-linear} prove Lemmas~\ref{cl:orb-sum}, \ref{cl:orb-time}, \ref{lm:retrograde}, and~\ref{cl:orb-distance-linear}, respectively.
	\subsection[Proof of Lemma~\ref*{cl:orb-sum}]{Proof of Lemma~\ref{cl:orb-sum}}\label{app:integration}
	In this subsection every bounded function $f$ is given by a sign formula defining its graph $\{(\mathbf b,y):y=f(\mathbf b)\}$, with a fixed bound on the total number of real variables. We use the cylindrical decompositions of Lemma~\ref{cl:orb-algebra}, computed so that, for each $1\le k\le d$, the projection polynomials in $x_1,\ldots,x_k$ include all derivatives with respect to $x_k$ of each of them; below, $(x,y)$ stands for $((x_1,\ldots,x_{k-1}),x_k)$. Where $p(x,\cdot)\not\equiv0$, a root $y$ of $p(x,\cdot)$ is determined among the roots by the signs $(\operatorname{sgn}\partial_y^j p(x,y))_{j=1}^{\deg_y p}$~\cite[Prop.~2.28]{bpr}.
	Let $d\ge1$ be an integer, let $a_0,\ldots,a_d\in\mathbb C$ with $a_d\ne0$, and take a root $z\in\mathbb C$ of $\sum_{i=0}^d a_i z^i$.
	\begin{claim}\label{cl:poly-root-bound}$|z|\le1+\max_{0\le i<d}|a_i/a_d|$.\end{claim}
	\begin{claimproof}
		For $|z|>1$, divide $\sum_{i=0}^da_iz^i=0$ by $a_d$ and apply the triangle inequality.
		\begin{equation}
			|z|^d=\left|-\sum_{i=0}^{d-1}(a_i/a_d)z^i\right|
			\le\max_{i<d}|a_i/a_d|\frac{|z|^d-1}{|z|-1}.
		\end{equation}
		Multiplication by $(|z|-1)/|z|^d$ gives $|z|-1\le(1-|z|^{-d})\max_{i<d}|a_i/a_d|\le\max_{i<d}|a_i/a_d|$. For $|z|\le1$, $|z|-1\le0$.
	\end{claimproof}
	Let $R=\{y\in\mathbb R:\exists\mathbf b,\ A(\mathbf b,y)\}$ be nonempty and bounded, where $A$ is a sign formula of input length $N$ and $\mathbf b$ ranges over the real coordinates other than $y$ in that formula. By Lemma~\ref{cl:orb-algebra}, compute a cylindrical decomposition for the polynomials of $A$ in which $y$ is the first variable, and its projection polynomials; after clearing denominators, those in $y$ alone lie in $\mathbb Z[y]$. Let $L$ be $N+2$ plus the maximum bit length of a coefficient of the nonzero projection polynomials in $\mathbb Z[y]$.
	\begin{claim}\label{cl:projected-range}$\log_2(1+\sup_{y\in R}|y|)\le L\le(N+2)^{O(1)}$.\end{claim}
	\begin{claimproof}
		Let $\mathcal P$ be the set of nonzero projection polynomials in $\mathbb Z[y]$. The truth value of $\exists\mathbf b,\ A(\mathbf b,y)$ is constant on each connected component of the complement in $\mathbb R$ of the set of real roots of the polynomials in $\mathcal P$, so
		\begin{equation}\label{eq:range-endpoint-roots}
			\{\inf R,\sup R\}\subseteq\partial R\subseteq\bigcup_{p\in\mathcal P}\{t\in\mathbb R:p(t)=0\}.
		\end{equation}
		Each $p(t)=\sum_{i=0}^d a_i t^i\in\mathcal P$ of degree $d>0$ has $|a_d|\ge1$ and $\max_i|a_i|\le2^{L-2}$. By~\eqref{eq:range-endpoint-roots} and Claim~\ref{cl:poly-root-bound},
		\[
		1+\sup_{y\in R}|y|=1+\max(|\inf R|,|\sup R|)\le2+2^{L-2}\le2^L .
		\]
		The coefficient lengths are at most the number $(N+2)^{O(1)}$ of bit operations in Lemma~\ref{cl:orb-algebra}. Thus, $L\le N+2+(N+2)^{O(1)}$.
	\end{claimproof}
	Let $p\ge1$ be an integer and let $z\in[-2^L,2^L]$ be a real number defined by a sign formula. Each comparison $2^pz<k+1$ is then a sign formula decided by Lemma~\ref{cl:orb-algebra}, and \hyperlink{supp-integer-bisection}{integer bisection} computes
	\[
	\lfloor2^p z\rfloor=\min\{k\in\mathbb Z:-2^{L+p}\le k\le2^{L+p},\ 2^p z<k+1\}.
	\]
	
	For integration and summation, the absolute error requested is $2^{-q}$ with $q\ge1$ in unary.
	The graph of $f$ has coordinates $(\mathbf b,y)$ with $\mathbf b=s$ or $\mathbf b=(x,s)$. In the cylindrical decomposition of Lemma~\ref{cl:orb-algebra} for the formula of the graph, let $u_j\in\mathbb Z[\mathbf b,y]$ be the polynomials of positive $y$-degree whose roots in $y$ define its sections, after clearing positive denominators, and let $U=\prod_j u_j$. For $p=\sum_\nu a_\nu X^\nu$ let $\|p\|_1=\sum_\nu|a_\nu|$. Then $\deg U=\sum_j\deg u_j$ and $\|U\|_1\le\prod_j\|u_j\|_1$. Let $C$ be an open cell of the decomposition of the $\mathbf b$-space contained in the domain of $f$. The graph has exactly one point above each $\mathbf b\in C$, whereas a sector over $C$ has infinitely many. Hence the graph over $C$ is a section, on which $U(\mathbf b,y)=0$. Let $\operatorname{lc}_y$ and $\operatorname{disc}_y$ denote the leading coefficient and discriminant in $y$, with $\operatorname{disc}_y=1$ in degree one.
	Fix the number of indeterminates. For nonzero $U\in\mathbb Z[\mathbf b,y]$, write $U=c\prod_j f_j^{e_j}$, where $c\in\mathbb Z\setminus\{0\}$, $e_j\ge1$, and the $f_j$ are distinct nonconstant primitive polynomials irreducible over $\Q$ with positive leading coefficient in lexicographic order.
	\begin{technicallemma}\label{lm:fixed-factorization}
		For $U$ and a square matrix over $\mathbb Z[\mathbf b]$ in dense encoding, $(c,(f_j,e_j)_j)$ and the determinant are computable in deterministic polynomial bit time~\cite[p.~469]{kaltofen}\cite[Alg.~8.17 and Rem.~8.19(b)]{bpr}.
	\end{technicallemma}
	\begin{technicallemma}\label{cl:squarefree-graph}
		In polynomial bit time one can compute $F\in\mathbb Z[\mathbf b,y]$ of positive $y$-degree with $F(\mathbf b,f(\mathbf b))=0$ on every open cell of the decomposition of the $\mathbf b$-space contained in the domain of $f$, and the nonzero polynomial $p=(\operatorname{lc}_y F)(\operatorname{disc}_y F)$.
	\end{technicallemma}
	\begin{proof}
		If $\deg_y U=0$, there is no $u_j$ and hence no section; return \mbox{$(F,p)=(y,1)$}. Otherwise apply Lemma~\ref{lm:fixed-factorization}, collecting the factors of $y$-degree zero in $a$.
		\begin{equation}\label{eq:graph-primitive-factors}
			U=a\prod_i f_i^{e_i},\quad 0\ne a\in\mathbb Z[\mathbf b],\quad
			F=\prod_i f_i,\quad \deg_y f_i>0.
		\end{equation}
		Fix an open cell $C$ of the $\mathbf b$-space over which the graph is the section $y=g(\mathbf b)$, a point $\mathbf b\in C$, and a point $\mathbf b'$ with $a(\mathbf b')\ne0$. For each integer $j\ge1$ define $\mathbf b_j=\mathbf b+(\mathbf b'-\mathbf b)/j$. Since $a(\mathbf b+t(\mathbf b'-\mathbf b))\ne0$ at $t=1$,
		\begin{equation}\label{eq:graph-dense-zero}
			\#\{j\ge1:a(\mathbf b_j)=0\}\le\deg a .
		\end{equation}
		By~\eqref{eq:graph-dense-zero} and $\mathbf b_j\to\mathbf b\in C$, for all sufficiently large $j$, $\mathbf b_j\in C$ and $a(\mathbf b_j)\ne0$. Then $U(\mathbf b_j,g(\mathbf b_j))=0$ and~\eqref{eq:graph-primitive-factors} imply $F(\mathbf b_j,g(\mathbf b_j))=0$. By continuity of $F,g$,
		\[
		F(\mathbf b,g(\mathbf b))=\lim_{j\to\infty} F(\mathbf b_j,g(\mathbf b_j))=0 .
		\]
		By Gauss's lemma, each $f_i$ is irreducible in $\mathbb Q(\mathbf b)[y]$. In characteristic zero 
		\[
		0\le\deg_y\partial_y f_i<\deg_y f_i,
		\]
		and reducing the product rule modulo $f_i$ gives
		\[
		\partial_yF\equiv(\partial_y f_i)\prod_{j\ne i}f_j\not\equiv0\pmod{f_i}.
		\]
		Thus, $\gcd(F,\partial_yF)=1$. For $d=\deg_y F$ the identity between $(\operatorname{lc}_yF)(\operatorname{disc}_yF)$ and the determinant of the Sylvester matrix $\operatorname{Syl}_y(F,\partial_yF)$, together with $\gcd(F,\partial_yF)=1$, gives
		\[
		p=(-1)^{d(d-1)/2}\det\operatorname{Syl}_y(F,\partial_yF)\ne0 .
		\]
		The Sylvester matrix $\operatorname{Syl}_y(F,\partial_yF)$ is $(2d-1)\times(2d-1)$ with entries $0$, $[y^i]F$ or $(i+1)[y^{i+1}]F$, where $[y^i]$ extracts a coefficient. Since $\dim\mathbf b\le2$, Lemma~\ref{lm:fixed-factorization} computes its determinant in polynomial bit time.
	\end{proof}
	For rationals $l<r$, let $f:[l,r]\to\mathbb R$ be bounded and continuous on each open interval of a finite partition of $[l,r]$. Take $F\in\mathbb Z[s,y]$ of positive $y$-degree with $F(s,f(s))=0$ on these intervals. Assume that the following polynomial is nonzero, as in Lemma~\ref{cl:squarefree-graph}.
	\begin{equation}\label{eq:quad-marks}
		p(s)=(\operatorname{lc}_y F)(s)(\operatorname{disc}_y F)(s).
	\end{equation}
	Let $\mathcal A$ contain exactly the partition endpoints (including $l,r$) and $\{\Re z:p(z)=0,\ l\le\Re z\le r\}$. When $f$ is given by a cylindrical decomposition, the partition endpoints are the finite endpoints in $[l,r]$ of its cells in $s$. For rational $0<\varepsilon\le1/4$, construct intervals, called panels, as follows.
	\begin{enumerate}
		\item Let $K=\{s\in[l,r]:\min_{z\in\mathcal A}|s-z|\ge\varepsilon\}$.
		\item Split $K$ at every point in $K\cap\{z\pm 2^j\varepsilon:z\in\mathcal A,\ j\in\mathbb Z_{\ge0},\ 2^j\varepsilon\le r-l\}$ and at any additional finite set of points in $K$.
		\item For each resulting interval $[u,v]$ with $v>u$, the panels are $[u+i(v-u)/128,\,u+(i+1)(v-u)/128]$ for $0\le i<128$.
	\end{enumerate}
	Fix $c\in\mathbb R$, $a>0$ and $x\in[c-a,c+a]$ with $[c-a,c+a]$ contained in one panel.
	\begin{claim}\label{cl:panel-clearance}$|s-z|\ge\varepsilon/2\quad(s,z\in\mathbb C,\ |s-x|\le 128a,\ p(z)=0)$.\end{claim}
	\begin{claimproof}
		Fix $z_0\in\mathcal A$. Let $[u,u+b]$ be the interval of step 3 that contains the panel. Then \mbox{$d=\min(|u-z_0|,|u+b-z_0|)\ge\varepsilon$} and $\{|z-z_0|:u<z<u+b\}=(d,d+b)$. For $j=\lfloor\log_2(d/\varepsilon)\rfloor$, step 2 gives
		\begin{equation}\label{eq:panel-dyadic-cut}
			2^{j+1}\varepsilon\notin(d,d+b),\quad
			b\le 2^{j+1}\varepsilon-d\le d .
		\end{equation}
		Since $[c-a,c+a]$ lies in one of the $128$ panels of $[u,u+b]$,
		\[
		2a\le b/128\le(2^{j+1}\varepsilon-d)/128\le d/128 .
		\]
		For a root $z$, take $z_0=\min(r,\max(l,\Re z))\in\mathcal A$. Then
		\[
		|s-z|\ge|x-z|-|s-x|\ge |x-z_0|-128a\ge d-d/2\ge\varepsilon/2.\qedhere
		\]
	\end{claimproof}
	Let $F(s,y)=\sum_i a_i(s)y^i$. Take $J$ equal to
	\begin{equation}\label{eq:panel-height}
		2+\left\lceil\log_2(1+\max_i\|a_i\|_1)\right\rceil+
		\deg_s F\left\lceil\log_2\frac{1+2\max(|l|,|r|)}{\min(1,\varepsilon/2)}\right\rceil .
	\end{equation}
	For every integer $k\ge0$, let $f^{(k)}$ denote the real derivative of order $k$, with $f^{(0)}=f$.
	\begin{claim}\label{cl:panel-holomorphic}$|f^{(k)}(x)|\le k!\,2^J(128a)^{-k}$.\end{claim}
	\begin{claimproof}
		By Claim~\ref{cl:panel-clearance} and the triangle inequality,
		\[
		|s-x|<128a+\varepsilon/4,\quad p(z)=0
		\quad\Longrightarrow\quad |s-z|>\varepsilon/4 .
		\]
		On $D=\{s\in\mathbb C:|s-x|<128a+\varepsilon/4\}$,~\eqref{eq:quad-marks} gives $(\operatorname{lc}_yF)(\operatorname{disc}_yF)\ne0$. For $d=\deg_y F$,
		\begin{equation}\label{eq:panel-simple-roots}
			\#\{w\in\mathbb C:F(s,w)=0\}=d,\quad F(s,w)=0\ \Longrightarrow\ \partial_yF(s,w)\ne0\quad(s\in D).
		\end{equation}
		Fix $s_0\in D$. By~\eqref{eq:panel-simple-roots} and the holomorphic implicit function theorem, some disk $U$ with $s_0\in U\subset D$ carries holomorphic functions $u_1,\ldots,u_d:U\to\mathbb C$ with
		\begin{equation}\label{eq:local-root-sheets}
			\{(s,w)\in U\times\mathbb C:F(s,w)=0\}=\bigsqcup_{i=1}^d\{(s,u_i(s)):s\in U\}.
		\end{equation}
		By~\eqref{eq:local-root-sheets}, the projection $\{(s,w)\in D\times\mathbb C:F(s,w)=0\}\to D$ is a covering of the simply connected disk $D$, so the monodromy theorem gives a holomorphic $u:D\to\mathbb C$ with $u(x)=f(x)$ and $F(s,u(s))=0$. The real interval $\{t\in\mathbb R:|t-x|<\varepsilon/4\}$ contains no partition endpoint, so $f$ is continuous on it. There the continuous functions $f$ and $u$ both satisfy $F(t,\cdot)=0$ and agree at $x$; since the roots of $F(t,\cdot)$ are simple by~\eqref{eq:panel-simple-roots}, $f(t)=u(t)$ on this interval.
		\par Let $(\operatorname{lc}_y F)(s)=c\prod_{j=1}^e(s-z_j)$, with multiplicity and $c\in\mathbb Z\setminus\{0\}$. Each $p(z_j)=0$. By Claim~\ref{cl:panel-clearance}, for $|s-x|\le128a$,
		\[
		|(\operatorname{lc}_y F)(s)|=|c|\prod_{j=1}^e|s-z_j|\ge\min(1,\varepsilon/2)^e .
		\]
		On the same disk $|a_i(s)|\le\|a_i\|_1(1+|x|+128a)^{\deg_s F}$. Since $256a\le r-l$, 
		\[
		1+|x|+128a\le1+2\max(|l|,|r|).
		\]
		Claim~\ref{cl:poly-root-bound} and~\eqref{eq:panel-height} give
		\[
		\sup_{|s-x|\le128a}|u(s)|\le2^J .
		\]
		\href{https://dlmf.nist.gov/1.9.iii}{Cauchy's integral formula} gives
		\[
		|f^{(k)}(x)|=|u^{(k)}(x)|\le
		\frac{k!}{2\pi}\frac{2\pi(128a)\,2^J}{(128a)^{k+1}}=k!\,2^J(128a)^{-k}.\qedhere
		\]
	\end{claimproof}
	Fix any closed subinterval of positive length of $[c-a,c+a]$. On this subinterval $\|\cdot\|_\infty$ denotes the supremum norm and, for $m\in\mathbb Z_{\ge1}$, $I_m f$ is the polynomial of degree at most $m$ that interpolates $f$ at the $m+1$ equally spaced points of the subinterval, endpoints included. Define
	\begin{equation}\label{eq:quad-weight}
		w_i=\int_0^1\prod_{\substack{0\le j\le m\\j\ne i}}\frac{mt-j}{i-j}\,dt\quad(0\le i\le m).
	\end{equation}
	\begin{technicallemma}\label{lm:exact-weights}
		For integers $m\ge1$ and $0\le i\le m$, $|w_i|\le\binom mi$. All $m!\operatorname{lcm}(1,\ldots,m+1)w_i$ are integers of $O(m\log(2m))$ bits computable in $m^{O(1)}$ bit operations.
	\end{technicallemma}
	\begin{proof}
		For $0\le j<m$ and $j\le t\le j+1$, bound $|t-h|$ by $j+1-h$ for $h\le j$ and by $h-j$ for $h>j$. All bounds are at least one. Since $m\ge j+1$, $\binom mj\ge\binom{j+1}j=j+1$. Thus,
		\[
		\prod_{0\le h\le m,\,h\ne i}|t-h|\le(j+1)!(m-j)!\le m!.
		\]
		In~\eqref{eq:quad-weight} the denominator has modulus $i!(m-i)!$, so $|w_i|\le\binom mi$.
		Fix $0\le i\le m$ and expand $\prod_{0\le j\le m,\,j\ne i}(mt-j)=\sum_{h=0}^m c_h t^h$. Termwise integration of~\eqref{eq:quad-weight} gives
		\[
		m!\operatorname{lcm}(1,\ldots,m+1)w_i
		=(-1)^{m-i}\binom mi\sum_{h=0}^m c_h\frac{\operatorname{lcm}(1,\ldots,m+1)}{h+1}\in\mathbb Z .
		\]
		Each factor $mt-j$ has coefficient sum at most $2m$. The integer numerator after integration therefore satisfies
		\begin{equation}\label{eq:weight-numerator-bits}
			\left|m!\operatorname{lcm}(1,\ldots,m+1)w_i\right|
			\le 2^m(m+1)!\sum_{h=0}^m|c_h|\le 2^m(m+1)!(2m)^m .
		\end{equation}
		Multiplying the $m$ linear factors takes $O(m^2)$ integer operations for each $i$. Successive gcd computations give the lcm. By~\eqref{eq:weight-numerator-bits} all intermediate integers have $O(m\log(2m))$ bits.
	\end{proof}
	\begin{claim}\label{cl:panel-error}$\|f-I_m f\|_\infty\le 2^{J-7(m+1)}$.\end{claim}
	\begin{claimproof}
		For the equally spaced nodes $t_0<\cdots<t_m$ in $[c-a,c+a]$ and $x\in[t_0,t_m]$, the arithmetic--geometric mean inequality and convexity give
		\begin{equation}\label{eq:supp-panel-geometric}
			\left(\prod_{i=0}^m|x-t_i|\right)^{1/(m+1)}
			\le\frac{\sum_{i=0}^m|x-t_i|}{m+1}
			\le\max_{z\in\{t_0,t_m\}}\frac{\sum_{i=0}^m|z-t_i|}{m+1}
			=\frac{(t_m-t_0)\sum_{i=0}^m i}{m(m+1)}=\frac{t_m-t_0}{2}\le a .
		\end{equation}
		Apply Claims~\ref{cl:lagrange-error} and~\ref{cl:panel-holomorphic} to~\eqref{eq:supp-panel-geometric}.
		\begin{equation}\label{eq:supp-panel-interpolation}
			\|f-I_m f\|_\infty\le\frac{a^{m+1}\sup|f^{(m+1)}|}{(m+1)!}
			\le a^{m+1}2^J(128a)^{-(m+1)}=2^{J-7(m+1)}.\qedhere
		\end{equation}
	\end{claimproof}
	For the precision $2^{-q}$, choose an integer $L$ at least the input length with $\max(|l|,|r|,\|f\|_\infty)\le2^L$. If $K$ is any integer at least $|\mathcal A|$, define
	\begin{equation}\label{eq:discarded-intervals}
		\varepsilon=2^{-q-L-\lceil\log_2(1+K)\rceil-5}.
	\end{equation}
	For the set $E=[l,r]\cap\bigcup_{z\in\mathcal A}(z-\varepsilon,z+\varepsilon)$,~\eqref{eq:discarded-intervals} gives
	\[
	\left|\int_E f(s)\,ds\right|\le2^L\sum_{z\in\mathcal A}2\varepsilon
	\le2^{-q-4}K/(1+K)<2^{-q-4}.
	\]
	Let $[a_h,b_h]$, $1\le h\le N$, be intervals with pairwise disjoint interiors, each contained in a panel, whose union is $[l,r]\setminus E$ up to finitely many points, for the $\varepsilon$ of~\eqref{eq:discarded-intervals}. Define $m=\max\{1,\lceil(J+q+L+5)/7\rceil-1\}$ and $s_{hi}=a_h+i(b_h-a_h)/m$ for $0\le i\le m$.
	\begin{claim}\label{cl:sum-quad-error}$\displaystyle\left|\int_l^r f(s)\,ds-\sum_{h=1}^N(b_h-a_h)\sum_{i=0}^m w_i f(s_{hi})\right|\le2^{-q-3}$.\end{claim}
	\begin{claimproof}
		By~\eqref{eq:quad-weight}, $(b_h-a_h)\sum_{i=0}^mw_if(s_{hi})=\int_{a_h}^{b_h}I_mf(s)\,ds$ for the interpolant $I_mf$ on $[a_h,b_h]$. Claim~\ref{cl:panel-error} and~\eqref{eq:discarded-intervals} bound the total error by
		\begin{equation}
			2K\varepsilon\,2^L+\sum_{h=1}^N(b_h-a_h)2^{J-7(m+1)}
			\le2^{-q-4}+(r-l)2^{-q-L-5}\le2^{-q-3}.\qedhere
		\end{equation}
	\end{claimproof}
	\begin{technicallemma}\label{cl:orb-integrate}
		Given rationals $l\le r$, a sign formula defining the graph of a bounded function $f:[l,r]\to\mathbb R$, and a unary integer $q\ge1$, one can compute $\int_l^r f(s)\,ds$ to absolute error $2^{-q}$ in polynomial bit time.
	\end{technicallemma}
	\begin{proof}
		For $l=r$, return $0$. Otherwise apply Claim~\ref{cl:projected-range} to $R=f([l,r])$ to obtain $L$ with $\|f\|_\infty\le2^L$, and increase $L$ to at least the input length. Compute $F$ and $p$ by Lemma~\ref{cl:squarefree-graph}, and a cylindrical decomposition for the formula of the graph together with the polynomials $s-l$, $s-r$ and $p$. The set $\mathcal A$ consists of $l$, $r$, the endpoints in $[l,r]$ of the cells in $s$, and
		\begin{equation}\label{eq:mark-projection}
			\{\Re z:p(z)=0,\ l\le\Re z\le r\}
			=\{u\in[l,r]:\exists v\in\mathbb R,\
			\Re p(u+\mathrm iv)=\Im p(u+\mathrm iv)=0\}.
		\end{equation}
		Lemma~\ref{cl:orb-algebra} computes~\eqref{eq:mark-projection} and all cell endpoints in polynomial time.
		Define $K=|\mathcal A|$, take $\varepsilon$ from~\eqref{eq:discarded-intervals} and $J$ from~\eqref{eq:panel-height}. In step 2, for each $j$ each $z\in\mathcal A$  contributes at most the two split points $z\pm2^j\varepsilon$. Hence the number $N$ of panels, taken as the intervals $[a_h,b_h]$, satisfies
		\begin{equation}\label{eq:quadrature-panel-count}
			N\le128\bigl(1+2K(2+\max(0,\lceil\log_2((r-l)/\varepsilon)\rceil))\bigr)=(L+q)^{O(1)} .
		\end{equation}
		Compute the $w_i$ by Lemma~\ref{lm:exact-weights}.
		For $1\le h\le N$ and $0\le i\le m$, let $t_{hi}=(b_h-a_h)w_if(s_{hi})$, which is the unique real $t$ satisfying
		\begin{equation}\label{eq:fixed-node-value}
			\exists(s,y)\in\operatorname{graph}(f):\
			ms=ma_h+i(b_h-a_h)\ \land\ t=(b_h-a_h)w_i y .
		\end{equation}
		Set $p\leftarrow q+2+\lceil\log_2(1+N(m+1))\rceil$. By Lemma~\ref{lm:exact-weights}, $|t_{hi}|\le2^{2L+m+1}$. Compute $k=\lfloor2^pt_{hi}\rfloor$ by the integer bisection described after Claim~\ref{cl:projected-range}, with $z=t_{hi}$ and this bound; each comparison is a sign formula built from~\eqref{eq:fixed-node-value} and decided by Lemma~\ref{cl:orb-algebra}. Set $\widehat t_{hi}\leftarrow2^{-p}k$. Then $0\le t_{hi}-\widehat t_{hi}<2^{-p}$. Claim~\ref{cl:sum-quad-error} gives
		\[
		\left|\sum_{h=1}^N\sum_{i=0}^m\widehat t_{hi}-\int_l^r f(s)\,ds\right|
		\le\frac{N(m+1)}{1+N(m+1)}2^{-q-2}+2^{-q-3}<2^{-q}.
		\]
		Summing the common-denominator dyadics requires $N(m+1)-1$ additions when $N>0$. Use zero for the empty sum. Equation~\eqref{eq:quadrature-panel-count} and the choice of $m$ bound the bit time by $(L+q)^{O(1)}$.
	\end{proof}
	
	\begin{technicallemma}\label{lm:discrete-sum}
		Given binary integers $l\le r$, a sign formula defining the graph of a bounded function $f:[l,r]\to\mathbb R$, and a unary integer $q\ge1$, one can compute $\sum_{k=l}^r f(k)$ to absolute error $2^{-q}$ in polynomial bit time.
	\end{technicallemma}
	\begin{proof}
		If $l=r$, compute $f(l)$ to error $2^{-q}$ by the bisection following Claim~\ref{cl:projected-range}. Otherwise let $F$ and $p$ be given by Lemma~\ref{cl:squarefree-graph}, and construct $\mathcal A$ and the panels on $[l,r]$ as before Claim~\ref{cl:panel-clearance}, with $\varepsilon=1/4$. Define
		\[
		\eta=2^{-q-\lceil\log_2(2+r-l)\rceil-1}.
		\]
		For each integer $k$ with $\min_{z\in\mathcal A}|k-z|\le1/4$, compute $f(k)$ once, to error $\eta$, by the bisection following Claim~\ref{cl:projected-range}. For each $z\in\mathcal A$ there is at most one such $k$ with $|k-z|\le1/4$:
		\begin{equation}\label{eq:exceptional-panel-integers}
			\#([z-1/4,z+1/4]\cap\mathbb Z)
			=1+\lfloor z+1/4\rfloor-\lceil z-1/4\rceil\le1 .
		\end{equation}
		For each panel $[A,B]$, the integers $k\in(A,B]$ not treated above are those of $[a,b]\cap\mathbb Z$, where
		\begin{equation}\label{eq:integer-panel-endpoints}
			(a,b)=\left(1+\lfloor A\rfloor,\ \lfloor B\rfloor-
			\left[B\in\mathbb Z\ \land\ \min_{z\in\mathcal A}|B-z|=1/4\right]\right).
		\end{equation}
		An integer $B$ with $\min_{z\in\mathcal A}|B-z|=1/4$ was treated in~\eqref{eq:exceptional-panel-integers}. Compute~\eqref{eq:integer-panel-endpoints} by integer bisection, each comparison being a sign formula decided by Lemma~\ref{cl:orb-algebra}. If $b<a$ the panel contributes nothing. Set $N=b-a+1$ and $m=\max\{1,\lceil(J+\log_2(1/\eta))/6\rceil-1\}$ using~\eqref{eq:panel-height}. For $N\le m$ compute each $f(k)$, $a\le k\le b$, to error $\eta$.
		For $N>m$ define
		\[
		t=\lceil\log_2(1/\eta)\rceil+m\lceil\log_2(1+2N)\rceil.
		\]
		The bisection following Claim~\ref{cl:projected-range} gives dyadics $y_j\in2^{-t}\mathbb Z$ with $|y_j-f(a+j)|\le2^{-t}$ for $0\le j\le m$.\newline For \mbox{$v=(v_0,\ldots,v_m)\in\mathbb R^{m+1}$} and $u\in\mathbb R$ define
		\begin{equation}\label{eq:sum-panel}
			p_v(u)=\sum_{h=0}^m\binom{u}{h}\sum_{j=0}^h(-1)^{h-j}\binom hjv_j,
		\end{equation}
		where $\binom{u}{h}=\prod_{i=0}^{h-1}(u-i)/h!$ and the empty product is $1$. Let $g=(f(a+j))_{j=0}^m$.
		\begin{proofclaim}\label{cl:integer-panel-error}$\max_{0\le u<N,\,u\in\mathbb Z}|p_y(u)-f(a+u)|\le2\eta$.\end{proofclaim}
		\begin{claimproof}
			At integers $0\le j\le u\le m$, the coefficient of $v_j$ in~\eqref{eq:sum-panel} is
			\begin{equation}\label{eq:integer-node-identity}
				\sum_{h=j}^u(-1)^{h-j}\binom uh\binom hj
				=\binom uj\sum_{h=j}^u(-1)^{h-j}\binom{u-j}{h-j}=[u=j].
			\end{equation}
			Thus, $p_g(j)=f(a+j)$ for $0\le j\le m$. If the panel has length $2A>0$, then $|(a+u)-(a+j)|\le2A$ for $0\le u<N$ and $0\le j\le m$. By Claims~\ref{cl:lagrange-error} and~\ref{cl:panel-holomorphic},
			\[
			|f(a+u)-p_g(u)|\le 2^J(2A/(128A))^{m+1}\le\eta\quad(0\le u\le N-1).
			\]
			For $u\in\{0,\ldots,N-1\}$ use $\binom uh\le N^h$ and $\sum_{j=0}^h\binom hj=2^h$ in~\eqref{eq:sum-panel}. Then
			\begin{equation}\label{eq:integer-rounded-nodes}
				|p_g(u)-p_y(u)|\le2^{-t}\sum_{h=0}^m(2N)^h\le2^{-t}(1+2N)^m\le\eta .
			\end{equation}
			The triangle inequality gives $|p_y(u)-f(a+u)|\le2\eta$.
		\end{claimproof}
		For $0\le h<N$, Pascal's identity gives
		\begin{equation}\label{eq:binomial-panel-sum}
			\sum_{u=0}^{N-1}\binom uh
			=\sum_{u=0}^{N-1}\left(\binom{u+1}{h+1}-\binom u{h+1}\right)
			=\binom N{h+1}.
		\end{equation}
		By~\eqref{eq:sum-panel} and~\eqref{eq:binomial-panel-sum},
		\[
		\sum_{u=0}^{N-1}p_y(u)=\sum_{h=0}^m\binom N{h+1}\sum_{j=0}^h(-1)^{h-j}\binom hj y_j.
		\]
		For $0\le h\le m<N$, compute $\binom N{h+1}=\binom Nh(N-h)/(h+1)\le N^{h+1}$ from $\binom N0=1$. Since $|y_j|\le1+\|f\|_\infty$, the integers obtained by multiplying the terms by $2^t$ satisfy
		\begin{equation}\label{eq:integer-panel-work-bits}
			\sum_{h=0}^m\binom N{h+1}\sum_{j=0}^h\binom hj |2^t y_j|
			\le 2^t(1+\|f\|_\infty)N\sum_{h=0}^m(2N)^h
			\le 2^t(1+\|f\|_\infty)N(1+2N)^m .
		\end{equation}
		There are $(m+1)(m+2)/2$ terms. Lemma~\ref{cl:orb-algebra}, Claim~\ref{cl:projected-range} and~\eqref{eq:integer-panel-work-bits} bound the bit time polynomially. By Claim~\ref{cl:integer-panel-error} and~\eqref{eq:integer-panel-endpoints}, the total error is at most
		\begin{equation}\label{eq:integer-sum-error}
			2(r-l+1)\eta
			=(r-l+1)\,2^{-q-\lceil\log_2(2+r-l)\rceil}<2^{-q}.\qedhere
		\end{equation}
	\end{proof}
	\begin{technicallemma}\label{lm:fiber-integrals}
		Let $l<r$ be integers, $c<d$ rationals, and $G:[l,r]\times[c,d]\to\mathbb R$ a bounded function given by a sign formula defining its graph. For unary $q'\ge1$, one can compute in polynomial bit time a finite set $\mathcal E\subseteq[l,r]\cap\mathbb Z$ and sign formulas defining the graphs of bounded functions $T_1,\ldots,T_N:[l,r]\to\mathbb R$ that vanish on $\mathcal E$. For each integer $k\in[l,r]\setminus\mathcal E$,
		\begin{equation}\label{eq:fiber-integral-accuracy}
			\left|\int_c^d G(k,s)\,ds-\sum_{i=1}^N T_i(k)\right|\le2^{-q'} .
		\end{equation}
	\end{technicallemma}
	\begin{proof}
		Apply Claim~\ref{cl:projected-range} with $R=G([l,r]\times[c,d])$. Increase its bound $L$ to at least the bit length of $(G,l,r,c,d)$. Then $\max(|c|,|d|,\sup|G|)\le2^L$.
		Apply Lemma~\ref{cl:squarefree-graph} with the variables ordered $x,s,y$, adding the polynomials $x-l,x-r,s-c,s-d$ to the cylindrical decomposition.
		\par Let $\mathcal P\subset\mathbb Z[x,s]\setminus\{0\}$ be the finite set consisting of the polynomials of this decomposition that define the sections in $s$ and the cells in $x$, with denominators cleared, together with the polynomial $p$ of~\eqref{eq:quad-marks} for $F$. For $p(x,s)=\sum_j p_j(x)s^j\in\mathcal P$,
		\begin{subequations}\label{eq:sum-exception}
			\begin{equation}
				\{x:p(x,\cdot)\equiv0\}=\bigcap_j\{x:p_j(x)=0\}.
			\end{equation}
			Since some $p_j\ne0$,
			\begin{equation}
				\#\{x:p(x,\cdot)\equiv0\}\le\min_{j:p_j\ne0}\deg p_j .
			\end{equation}
		\end{subequations}
		For real $x\in[l,r]$ with $p(x,\cdot)\not\equiv0$ for every $p\in\mathcal P$, define
		\begin{equation}\label{eq:parameter-marks}
			\mathcal A(x)=\{c,d\}\cup
			\{z\in[c,d]:\exists v\in\mathbb R,\ \exists p\in\mathcal P,\
			\Re p(x,z+\mathrm iv)=\Im p(x,z+\mathrm iv)=0\}.
		\end{equation}
		Each $p(x,\cdot)$, $p\in\mathcal P$, has at most $\deg_s p$ distinct complex roots, so
		\[
		|\mathcal A(x)|\le2+\sum_{p\in\mathcal P}\deg_s p.
		\]
		Choose $\varepsilon$ by~\eqref{eq:discarded-intervals} with $K=2+\sum_{p\in\mathcal P}\deg_s p$ and $q=q'$.  Let $a_i=[y^i]F$, and let $[x^js^t]a_i$ denote the coefficient of $x^js^t$ in $a_i$. For $k\in[l,r]\cap\mathbb Z$,
		\begin{equation}\label{eq:fiber-coefficients}
			\|a_i(k,\cdot)\|_1\le\sum_{j,t}|[x^js^t]a_i|\,|k|^j
			\le\|a_i\|_1(1+|l|+|r|)^{\deg_x F}.
		\end{equation}
		If $p(k,\cdot)\not\equiv0$ for all $p\in\mathcal P$, the leading coefficient in $s$ of $(\operatorname{lc}_yF)(k,\cdot)$ is a nonzero integer. By~\eqref{eq:panel-height} and~\eqref{eq:fiber-coefficients}, the quantity~\eqref{eq:panel-height} for $F(k,\cdot,\cdot)$ on $[c,d]$ is at most the following $J$, which is used for all such $k$:
		\begin{align}
			J={}&2+\left\lceil\log_2\!\left(1+(1+|l|+|r|)^{\deg_x F}\max_i\|a_i\|_1\right)\right\rceil\notag\\
			&+\deg_s F\left\lceil\log_2\frac{1+2\max(|c|,|d|)}{\min(1,\varepsilon/2)}\right\rceil .\label{eq:fiber-height}
		\end{align}
		Take $m=\max\{1,\lceil(J+q'+L+5)/7\rceil-1\}$, so $2^{J-7(m+1)}\le2^{-q'-L-5}$. For $c\le s\le d$, call $s$ retained when
		\begin{equation}\label{eq:retained-parameter-test}
			\neg\exists z\in\mathcal A(x):\ (s-z)^2<\varepsilon^2 .
		\end{equation}
		The split points are $c$, $d$ and each retained $s$ satisfying
		\begin{equation}\label{eq:finite-shifts}
			(s-z)^2=4^j\varepsilon^2,\quad z\in\mathcal A(x),\quad j\in\mathbb Z,\quad 0\le j\le\log_2((d-c)/\varepsilon).
		\end{equation}
		The number of values of $j$ in~\eqref{eq:finite-shifts} is
		\begin{equation}\label{eq:fiber-shift-count}
			\#\{j\in\mathbb Z_{\ge0}:2^j\varepsilon\le d-c\}
			=\max\{0,1+\lfloor\log_2((d-c)/\varepsilon)\rfloor\} .
		\end{equation}
		Substitute~\eqref{eq:parameter-marks} in~\eqref{eq:retained-parameter-test} and~\eqref{eq:finite-shifts}. By Lemma~\ref{cl:orb-algebra}, compute quantifier-free formulas in $(x,s)$ equivalent to the two results, and a cylindrical decomposition in the order $x,s$ for these formulas, $\mathcal P$, $x-l$, $x-r$ and the coefficients $p_j$ of~\eqref{eq:sum-exception}.
		Let $S$ be the set of $x\in[l,r]$ that form one-point cells of this decomposition. For each $x\in S$, compute $\lceil x\rceil$ by integer bisection as after Claim~\ref{cl:projected-range}. Define
		\begin{equation}\label{eq:fiber-exceptional-integers}
			\mathcal E=S\cap\mathbb Z=\{\lceil x\rceil:x\in S,\ x=\lceil x\rceil\}.
		\end{equation}
		By Lemma~\ref{cl:orb-algebra} and~\eqref{eq:fiber-shift-count}, the decomposition has at most $(L+q^{\prime})^{O(1)}$ cells, so $|\mathcal E|\le|S|\le(L+q^{\prime})^{O(1)}$.
		Over an open cell $C$ in $x$, consider consecutive sections $u(x)<v(x)$ in $s$ such that $\min_{z\in\mathcal A(x)}|s-z|\ge\varepsilon$ for $u(x)<s<v(x)$; by continuity in $s$ the inequality also holds at $s=u(x)$ and $s=v(x)$. For $0\le h<128$ integral, take
		\[
		(a(x),b(x))=(u(x),u(x))+\tfrac{v(x)-u(x)}{128}(h,h+1).
		\]
		The interval $[a(x),b(x)]$ contains no point of $\mathcal A(x)$ in its interior, and $G(x,\cdot)$ is continuous on it. Consider the terms
		\begin{equation}\label{eq:sum-node}
			(b(x)-a(x))w_i\,G\!\left(x,a(x)+\frac{i}{m}(b(x)-a(x))\right)\quad(0\le i\le m).
		\end{equation}
		Let $x_0$ be the sample point of $C$ given by Lemma~\ref{cl:orb-algebra}. For each $w\in\{u,v\}$ choose a polynomial $p$ of the decomposition with $p(x,w(x))=0$ and $p(x,\cdot)\not\equiv0$ on $C$. The signs of $\partial_s^jp(x,w(x))$, $0\le j\le\deg_sp$, do not depend on $x\in C$. By the Thom encoding~\cite[Prop.~2.28]{bpr}, for $x\in C$,
		\begin{equation}\label{eq:fiber-section-test}
			(x,z)\in\operatorname{graph}(w)\iff
			\bigwedge_{j=0}^{\deg_s p}
			\operatorname{sgn}(\partial_s^j p(x,z))=\operatorname{sgn}(\partial_s^j p(x_0,w(x_0))).
		\end{equation}
		For $x\in C$, the value $T$ of~\eqref{eq:sum-node} is the unique real $T$ satisfying the following formula, in which membership in $\operatorname{graph}(u)$ and $\operatorname{graph}(v)$ is expressed by~\eqref{eq:fiber-section-test}:
		\begin{equation}\label{eq:quadrature-node-test}
			\begin{aligned}
				\exists A,B,y\in\mathbb R:\ & (x,A)\in\operatorname{graph}(u)\ \land\ (x,B)\in\operatorname{graph}(v)\\
				&\land\ \left(x,A+\frac{hm+i}{128m}(B-A),y\right)\in\operatorname{graph}(G)
				\ \land\ 128T=(B-A)w_i y .
			\end{aligned}
		\end{equation}
		Lemma~\ref{cl:orb-algebra} eliminates $A,B,y$ in~\eqref{eq:quadrature-node-test}.
		Let $T_1,\ldots,T_N$ be the functions of $x$ given by~\eqref{eq:sum-node} for all $C$, all such pairs $(u,v)$, and all $h,i$, each extended by zero outside its cell $C$. Each pair $(u,v)$ contributes $128(m+1)$ functions, so the bound $(L+q')^{O(1)}$ on the number of cells gives \mbox{$N=(L+q')^{O(1)}$}. Lemma~\ref{lm:exact-weights} gives
		\[
		\max_{1\le i\le N}\|T_i\|_\infty\le(d-c)2^m\sup|G|\quad(N>0).
		\]
		Fix $k\in([l,r]\cap\mathbb Z)\setminus\mathcal E$. Then $k$ lies in an open cell $C$, and Lemma~\ref{cl:squarefree-graph} and~\eqref{eq:parameter-marks} give
		\begin{equation}\label{eq:retained-fiber-graph}
			F(k,s,G(k,s))=0\quad(s\in[c,d]\setminus\mathcal A(k)).
		\end{equation}
		Claim~\ref{cl:sum-quad-error} for $f=G(k,\cdot)$, with $J$ from~\eqref{eq:fiber-height}, the intervals $[a(k),b(k)]$ of~\eqref{eq:sum-node} and~\eqref{eq:retained-fiber-graph}, gives
		\[
		\left|\int_c^dG(k,s)\,ds-\sum_{i=1}^N T_i(k)\right|\le2^{-q'-3}<2^{-q'}.\qedhere
		\]
	\end{proof}
	
	Let $l\le r$ be binary integers, $c\le d$ rationals, and $q\ge1$ a unary integer. Let $G:[l,r]\times[c,d]\to\mathbb R$ be bounded and given by a sign formula defining its graph.
	\begin{technicallemma}\label{cl:orb-sum}
		In polynomial bit time one can approximate $\sum_{k=l}^r\int_c^dG(k,s)\,ds$ to absolute error $2^{-q}$.
	\end{technicallemma}
	
	\begin{proof}
		\begin{enumerate}
			\item If $c=d$, return $0$. If $l=r$, return the approximation to $\int_c^dG(l,s)\,ds$ from Lemma~\ref{cl:orb-integrate} with error at most $2^{-q}$.
			\item Set $q'\leftarrow q+\lceil\log_2(r-l+1)\rceil+1$. Compute $\mathcal E,T_1,\ldots,T_N$ by Lemma~\ref{lm:fiber-integrals} at precision $2^{-q'}$.
			\item For $k\in\mathcal E$, compute $\widehat I_k$ within $2^{-q'}$ of $\int_c^dG(k,s)\,ds$ by Lemma~\ref{cl:orb-integrate}. For $1\le i\le N$, compute $\widehat S_i$ within $2^{-q-\lceil\log_2(2+N)\rceil-2}$ of $\sum_{k=l}^rT_i(k)$ by Lemma~\ref{lm:discrete-sum}.
			\item Return $\sum_{k\in\mathcal E}\widehat I_k+\sum_{i=1}^N\widehat S_i$.
		\end{enumerate}
		Since $T_i|_{\mathcal E}=0$, the error satisfies
		\begin{equation}\label{eq:integer-fiber-total-error}
			\begin{aligned}
				&\left|\sum_{k=l}^r\int_c^dG(k,s)\,ds-\left(\sum_{k\in\mathcal E}\widehat I_k+\sum_{i=1}^N\widehat S_i\right)\right|\\
				&\le\sum_{k\in\mathcal E}\left|\int_c^d G(k,s)\,ds-\widehat I_k\right|
				+\sum_{\substack{l\le k\le r\\k\notin\mathcal E}}\left|\int_c^d G(k,s)\,ds-\sum_{i=1}^N T_i(k)\right|
				+\sum_{i=1}^N\left|\sum_{k=l}^r T_i(k)-\widehat S_i\right|.
			\end{aligned}
		\end{equation}
		By~\eqref{eq:fiber-integral-accuracy} and step 3, the right side of~\eqref{eq:integer-fiber-total-error} is at most $(r-l+1)2^{-q'}+N2^{-q-2}/(2+N)<2^{-q}$.
		By Lemma~\ref{lm:fiber-integrals}, $|\mathcal E|$, $N$ and the input lengths of all calls to Lemmas~\ref{cl:orb-integrate} and~\ref{lm:discrete-sum} are polynomially bounded.
	\end{proof}
	\subsection[Proof of Lemma~\ref*{cl:orb-time}]{Proof of Lemma~\ref{cl:orb-time}}\label{app:clocks}
	Fix a closed formula $\Phi$ with its grid and the data $\widetilde m_i$, $\widetilde x_i(0)$, $\dot{\widetilde x}_i(0)$ of Appendix~\ref{app:launch}. Let $Y_i^0$, $\kappa_i$, $t_0$ and $Z_{\rm far}$ be as in Subsection~\ref{app:energy}.
	\begin{technicallemma}\label{lm:clock-evaluation}
		Given $I_{\rm grid}$, $(\widetilde m_j,\widetilde x_j(0),\dot{\widetilde x}_j(0))_{j=1,2}$, $i\in\{1,2\}$, a dyadic $t\ge0$ and a unary integer $q\ge1$, one can compute $\arg Y_i^0(t)$ and $(\arg Y_i^0)'(t)$, for the continuous $\arg Y_i^0$ with $|\arg Y_i^0(0)-\varphi_i(0)|<\pi$, to absolute error $2^{-q}$ in polynomial bit time.
	\end{technicallemma}
	\begin{proof}
		Let $a,e$ and the coordinates $(x)_1,(x)_2$ be those of~\eqref{eq:ellipse-axes} for the state $(X_i(0),\dot X_i(0)/\sqrt{\kappa_i})$. Define $L=X_i(0)\times\dot X_i(0)$. Compute $u_0$ with $|u_0|<2\pi$ by~\eqref{eq:lift-chart} from the unit vector
		\begin{equation}\label{eq:binary-clock-launch}
			n(u_0)=\left(\frac{(X_i(0))_1}{a}+e,\frac{(X_i(0))_2}{a\sqrt{1-e^2}}\right).
		\end{equation}
		By~\eqref{eq:binary-clock-launch} and~\eqref{eq:kepler-parameter-rate}, the value $\mathcal M(t)$ at time $t$ of $u-e\sin u$ along $Y_i^0$, continuous in $t$ from $u_0$ at $t=0$, is
		\begin{equation}\label{eq:binary-clock}
			\mathcal M(t)=u_0-e\sin u_0+t\,\operatorname{sgn}(L)\sqrt{\kappa_i}\,a^{-3/2}.
		\end{equation}
		Compute intervals of width $\eta\le1/4$ containing $\pi$, $u_0-e\sin u_0$ and $\operatorname{sgn}(L)\sqrt{\kappa_i}\,a^{-3/2}$. For any $\widehat\pi$ in the first interval and any $\widehat{\mathcal M}(t)$ given by~\eqref{eq:binary-clock} with points of the other two,
		\begin{equation}\label{eq:clock-turn-division}
			\left|\frac{\widehat{\mathcal M}(t)}{2\widehat\pi}-\frac{\mathcal M(t)}{2\pi}\right|
			\le\frac{(1+t)\eta}{2(\pi-\eta)}+\frac{|\mathcal M(t)|\eta}{2\pi(\pi-\eta)}
			\le P(1+t)\eta .
		\end{equation}
		Compute an integer $j$ as follows.
		\begin{enumerate}
			\item For $\eta=2^{-2},2^{-3},\ldots$, compute from these intervals an interval containing $\mathcal M(t)/(2\pi)$, with endpoints rounded outwards to multiples of $\eta$. Stop at the first such interval of width at most $1/2$.
			\item Let $r$ be its midpoint. Set $j\leftarrow\lfloor r+1/2\rfloor$.
		\end{enumerate}
		By~\eqref{eq:clock-turn-division}, the widths tend to zero, and
		\begin{equation}\label{eq:clock-turn-offset}
			\left|\mathcal M(t)/(2\pi)-j\right|\le\left|\mathcal M(t)/(2\pi)-r\right|+|r-j|\le1/4+1/2.
		\end{equation}
		Let $u$ solve $u-e\sin u=\mathcal M(t)-2\pi j$.
		By~\eqref{eq:clock-turn-offset}, $|u|\le3\pi/2+e<6$. A dyadic interval $[a',b']$ containing $1-e$, of width $\le(1-e)/3$, satisfies $0<a'\le b'\le2a'$. Since $1-e\ge1/P$, such an interval is found using $O(\log H)$ fractional bits. Compute $u$ by Claim~\ref{cl:bisect-root} on $[-6,6]$ with $c=a'$.
		If $j$ is replaced by $j+l$ with $l\in\mathbb Z$, the solution $u$ is replaced by $u-2\pi l$. By~\eqref{eq:kepler-lift}, $f(u-2\pi l)=f(u)-2\pi l$, so
		\[
		2\pi(j+l)+f(u-2\pi l)=2\pi(j+l)+f(u)-2\pi l=2\pi j+f(u).
		\]
		\par Equation~\eqref{eq:ray-launch-clock}, whose derivation applies to $x=y_i$ because $\varphi_i(t_r)=\pi/2$ by~\eqref{eq:reference-paths}, gives $\arg y_i(0)=\varphi_i(0)$. Define $z=y_i(0)/\|y_i(0)\|$ and \mbox{$z'=X_i(0)/\|X_i(0)\|$}. Claim~\ref{cl:initial-state} gives $z\cdot z'>1/2$. Hence the value of $\arg Y_i^0(0)$ within $\pi$ of $\arg y_i(0)$ is
		\begin{subequations}\label{eq:clock-values}
			\begin{equation}
				\arg Y_i^0(0)=\arg y_i(0)+2\arctan\big((z\times z')/(1+z\cdot z')\big).
			\end{equation}
			By~\eqref{eq:binary-clock} and the continuity of $f$ along the orbit, with a right side that is unchanged under $u_0\mapsto u_0+2\pi l$,
			\begin{equation}
				\arg Y_i^0(t)=\arg Y_i^0(0)+2\pi j+f(u)-f(u_0).
			\end{equation}
			By $(d/dt)\arg Y_i^0=L/\|Y_i^0\|^2$ and $\|Y_i^0\|=a(1-e\cos u)$,
			\begin{equation}
				(\arg Y_i^0)'(t)=L/\big(a^2(1-e\cos u)^2\big).
			\end{equation}
		\end{subequations}
		For this $j$, recompute the three intervals preceding~\eqref{eq:clock-turn-division} with width $\eta>0$, and let $\widehat\pi$, $\widehat{\mathcal M}(t)$ be obtained from points of them. By~\eqref{eq:clock-turn-offset},
		\begin{equation*}
			|j|\le \tfrac34+|\mathcal M(t)|/(2\pi)\le P(1+t).
		\end{equation*}
		Also,
		\begin{equation*}
			\big|(\widehat{\mathcal M}(t)-2j\widehat\pi)-(\mathcal M(t)-2j\pi)\big|
			\le (1+t+2|j|)\eta .
		\end{equation*}
		If $\widehat u$ and $\widehat e$ satisfy $|\widehat u-\widehat e\sin\widehat u-(\widehat{\mathcal M}(t)-2j\widehat\pi)|\le\eta$ and $|\widehat e-e|\le\eta$, Claim~\ref{cl:inverse-anomaly} gives
		\begin{equation*}
			|\widehat u-u|\le (1-e)^{-1}(3+t+2|j|)\eta\le P(1+t)\eta .
		\end{equation*}
		In~\eqref{eq:kepler-lift}, $1-e\cos u\ge1-e\ge1/P$ and $1+n(u/2)\cdot n(f/2)>1$. Apply Claim~\ref{cl:finite-expression} to the evaluation of $\arg Y_i^0(0)$, $f(u)-f(u_0)$ and the third line of~\eqref{eq:clock-values}, and add $2|j|\eta$ for the term $2\pi j$. For some fixed $C>0$, the resulting intervals containing $\arg Y_i^0(t)$ and $(\arg Y_i^0)'(t)$ have width at most $H^{C/s_b}(1+t)\eta$. At $\eta=2^{-p}$,
		\begin{equation}\label{eq:lifted-clock-output-bits}
			p\ge q+\left\lceil(C/s_b)\log_2 H+\log_2(1+t)\right\rceil
			\implies H^{C/s_b}(1+t)2^{-p}\le2^{-q}.
		\end{equation}
		\begin{enumerate}
			\item For $p=1,2,4,\ldots$, compute intervals containing $\arg Y_i^0(t)$ and $(\arg Y_i^0)'(t)$ as above with $\eta=2^{-p}$. Stop when both widths are at most $2^{-q}$.
			\item Return the midpoints of the two intervals.
		\end{enumerate}
		Equation~\eqref{eq:lifted-clock-output-bits} bounds the last $p$ by $O(q+\log H+\log(1+t))$. By~\eqref{eq:kepler-eval}, the bit time is polynomial in $q+\log H$ and the binary encoding length of $t$.
	\end{proof}
	
	\begin{technicallemma}\label{cl:time-angular-output}
		Given $I_{\rm grid}$, $(\widetilde m_i,\widetilde x_i(0),\dot{\widetilde x}_i(0))_{i=1,2}$ and a unary integer $q\ge1$, one can approximate $(t_0,\vartheta,\omega_1,\omega_2)$ by dyadics with maximum error $2^{-q}$ in polynomial bit time.
	\end{technicallemma}
	\begin{proof}
		Compute $B=2\ell_{4m+1}$ by $T_{\rm pair}$ and $H=2^{b s_b^2}$ from $\alpha$. Lemma~\ref{lm:independent-clocks} gives $0<t_0<H^2$, and $\psi^0(t_0)=2\pi(2H+1)B$ by the definition of $t_0$. For $0\le t\le H^2$, $L_i=X_i(0)\times\dot X_i(0)$ satisfies $|L_i|\ge h/2$ and $\|Y_i^0(t)\|\le8$ by the beginning of Subsection~\ref{app:energy}. These bounds and $h^{-1}\le H^{2/s_b}\le\sqrt H$ give
		\[
		(\psi^0)'(t)=\sum_{i=1}^2|L_i|/\|Y_i^0(t)\|^2\ge h/64\ge H^{-2}.
		\]
		\begin{enumerate}
			\item Set $p\leftarrow q+5\log_2 H$ and $c\leftarrow H^{-2}$.
			\item For each $t$ at which step 3 evaluates its function, compute $\arg Y_1^0(t)$ and $\arg Y_2^0(t)$ to error $c2^{-p-3}$ by Lemma~\ref{lm:clock-evaluation}. Use~\eqref{eq:kepler-eval} to evaluate $\pi$ to $c2^{-p-3}/((2H+1)B)$.
			\item Apply Claim~\ref{cl:bisect-root} on $[0,H^2]$ to $\psi^0(t)-2\pi(2H+1)B$, where the approximate value $R(t)$ of this function comes from step 2 and $c$ is the lower bound on its derivative.
		\end{enumerate}
		The errors in $\arg Y_1^0(t)$ and $\arg Y_2^0(t)$ contribute at most $2c2^{-p-3}$, and the error in $2\pi(2H+1)B$ contributes at most $2c2^{-p-3}$. Thus,
		\begin{equation}\label{eq:observation-bisection-residual}
			|R(t)-(\psi^0(t)-2\pi(2H+1)B)|\le(2+2)c2^{-p-3}=c2^{-p-1}.
		\end{equation}
		After at most $p+2\log_2 H$ bisections, $|\widehat t_0-t_0|\le2^{-p}$. At $\widehat t_0$ evaluate $\arg Y_1^0-2\pi HB$ and $(\arg Y_i^0)'$ to $2^{-p}$. By Lemma~\ref{lm:independent-clocks}, $\arg Y_1^0(t_0)-2\pi HB=\vartheta$, and $(\arg Y_i^0)'(t_0)=\omega_i$ by the definition of $\omega_i$. By Lemma~\ref{cl:elliptic-complete} with $|L_i|\ge h/2$ and $\kappa_i\le2$, and by $\|\dot Y_i^0\|^2<2\kappa_i/\|Y_i^0\|$, $\|Y_i^0\|\ge h^2/16$ and $\|\dot Y_i^0\|\le8/h$. For $\varphi=\arg Y_i^0$, $|\dot\varphi|\le\|\dot Y_i^0\|/\|Y_i^0\|\le128h^{-3}$ and
		\[
		|\ddot\varphi|=2|\dot\varphi|\,|Y_i^0\cdot\dot Y_i^0|/\|Y_i^0\|^2
		\le 2(8/h)^2(16/h^2)^2=2^{15}h^{-6}.
		\]
		By the mean-value theorem, replacing $t_0$ by $\widehat t_0$ changes each $\arg Y_i^0$ and $(\arg Y_i^0)'$ by at most $2^{15}h^{-6}|\widehat t_0-t_0|$. Including the evaluation error $2^{-p}$ gives
		\begin{equation}\label{eq:observation-angular-error}
			(1+2^{15}h^{-6})2^{-p}\le (H^{-5}+2^{15}H^{-2})2^{-q}\le2^{-q}.
		\end{equation}
		Since $B\le2H$, \eqref{eq:observation-bisection-residual} needs at most
		\begin{equation}\label{eq:clock-test-bits}
			p+3+\lceil\log_2((2H+1)BH^2)\rceil\le q+9\log_2 H+6
		\end{equation}
		fractional bits for $\pi$. The evaluations of $\arg Y_i^0$ in step 2 use $p+3+2\log_2 H$ bits. Since $\log_2 H=bs_b^2\le b\lceil\log_2 b\rceil^2$, \eqref{eq:kepler-eval} and Lemma~\ref{lm:clock-evaluation} give polynomial bit time.
	\end{proof}
	
	For real $k\in[-H,H]$ and $s\in\mathbb R$, define
	\begin{equation}\label{eq:offset-clocks}
		(v_1(k,s),v_2(k,s))=
		\left(M_1^{-1}(s),M_2^{-1}\!\left(-(1+H^{-1})s-2\pi(k+1/3)/H\right)\right).
	\end{equation}
	Set $z_i(k,s)=r_i(v_i(k,s))n(v_i(k,s))$ for $i=1,2$.
	Fix $\ell,k\in\mathbb Z$ with $|k|\le H$ and $s\in\mathbb R$. Let $t=1+2\pi(H\ell+k)+s$. By~\eqref{eq:reference-paths}, with $\arg y_i=\varphi_i$,
	\begin{subequations}\label{eq:time-cuts}
		\begin{equation}
			M_1(\arg y_1(t))-2\pi(H\ell+k)=s.
		\end{equation}
		Also,
		\begin{equation}
			M_2(\arg y_2(t))+2\pi((H+1)\ell+k)=-(1+H^{-1})s-2\pi(k+1/3)/H .
		\end{equation}
	\end{subequations}
	By~\eqref{eq:time-cuts}, \eqref{eq:offset-clocks} and $M_i(v+2\pi)=M_i(v)+2\pi$, $\varphi_1(t)=v_1(k,s)+2\pi(H\ell+k)$ and $\varphi_2(t)=v_2(k,s)-2\pi((H+1)\ell+k)$. Hence
	\begin{equation*}
		y_i(t)=z_i(k,s).
	\end{equation*}
	Since $dt=ds$,
	\begin{equation*}
		\dot y_i(t)=\partial_s z_i(k,s).
	\end{equation*}
	Subtracting the formulas for $\varphi_1(t)$ and $\varphi_2(t)$ and using $\psi_y=\varphi_1-\varphi_2$ gives
	\begin{equation*}
		\psi_y(t)-2\pi((2H+1)\ell+2k)=v_1(k,s)-v_2(k,s).
	\end{equation*}
	Set $K_k(s)=0$ if $k^{10}\le H^9$ or $|v_1(k,s)-v_2(k,s)|>\pi$. Otherwise set 
	\[
	w=t_0-1-2\pi k-s-\pi H(B-1+2[k<0]).
	\]
	With $z(k,\cdot)=(z_1(k,\cdot),z_2(k,\cdot))$ in~\eqref{eq:reference-integrand}, set
	\begin{equation}\label{eq:reduced-integrand}
		K_k(s)=B h_{z(k,\cdot)}(s;w)+[k=H]\,[0\le 1+s\le t_0]\,h_{z(k,\cdot)}(s;t_0-1-s).
	\end{equation}
	
	\begin{technicallemma}\label{cl:far-periods}
		$Z_{\rm far}=\sum_{k=-H}^H\int_{-11}^{11}K_k(s)\,ds$.
	\end{technicallemma}
	\begin{proof}
		Fix $\ell,k\in\mathbb Z$ with $|k|\le H$ and $t=1+2\pi(H\ell+k)+s$, $s\in\mathbb R$.
		\begin{proofclaim}\label{cl:reference-window}$|\psi_y(t)-2\pi((2H+1)\ell+2k)|\le\pi\ \Longrightarrow\ |s|<11$.\end{proofclaim}
		\begin{claimproof}
			Since $M_i(\pi/2)=0$, $M_i(v+2\pi)=M_i(v)+2\pi$ and $M_i$ increases, $|M_i(v)-v+\pi/2|\le2\pi$. Let $v_i=v_i(k,s)$. By~\eqref{eq:offset-clocks} and the hypothesis,
			\begin{equation}\label{eq:clock-window-residual}
				\left|(2+H^{-1})s+2\pi(k+1/3)/H\right|
				=|M_1(v_1)-M_2(v_2)|\le2\pi+|v_1-v_2|+2\pi\le5\pi .
			\end{equation}
			Using $|k|\le H$ in~\eqref{eq:clock-window-residual} gives $|s|\le\pi(7+2/(3H))/(2+1/H)<7\pi/2<11$.
		\end{claimproof}
		
		Since $0\le 2k+(2H+1)[k<0]\le 2H$, $\lfloor((2H+1)\ell+2k)/(2H+1)\rfloor=\ell-[k<0]$. Therefore,
		\[
		0\le(2H+1)\ell+2k<(2H+1)B\quad\Longleftrightarrow\quad [k<0]\le\ell\le B-1+[k<0].
		\]
		Substitute $\ell=[k<0]+j$ and $\sum_{j=0}^{B-1}j=B(B-1)/2$.
		\begin{equation}\label{eq:block-weight}
			B^{-1}\sum_{\ell=[k<0]}^{B-1+[k<0]}(t_0-1-2\pi(H\ell+k)-s)
			=t_0-1-2\pi k-s-\pi H(B-1+2[k<0]).
		\end{equation}
		By Claim~\ref{cl:full-passages}, $0<\psi_y(0)+2\pi<\pi$ and $|\psi_y(t_0)-2\pi(2H+1)B|<\pi$. Since $\psi_y$ is increasing,
		\[
		I_j(y)\subseteq[0,t_0]\quad\Longleftrightarrow\quad 0\le j<(2H+1)B \quad(j\in\mathbb Z).
		\]
		The only other $j$ with $I_j(y)\cap[0,t_0]\ne\varnothing$ are $j=-1$ and $j=(2H+1)B$. For $j=-1$, $(\ell,k)=(-1,H)$ gives $t=1+s$. For $j=(2H+1)B$, $(\ell,k)=(B,0)$ gives $k^{10}=0\le H^9$.
		Fix $k\in[-H,H]\cap\mathbb Z$ with $k^{10}>H^9$ and $s\in\mathbb R$ with $|v_1(k,s)-v_2(k,s)|\le\pi$. By Claim~\ref{cl:reference-window}, $|s|<11$. By~\eqref{eq:reference-integrand}, $w\mapsto h_{z(k,\cdot)}(s;w)$ is affine. By~\eqref{eq:block-weight}, therefore,
		\[
		\sum_{\ell=[k<0]}^{B-1+[k<0]}h_{z(k,\cdot)}(s;t_0-1-2\pi(H\ell+k)-s)=B h_{z(k,\cdot)}(s;w).
		\]
		The term with $[k=H]$ in~\eqref{eq:reduced-integrand} accounts for $I_{-1}(y)\cap[0,t_0]$, where $t=1+s$. By~\eqref{eq:passage-overlap} and $dt=ds$, the definition of $Z_{\rm far}$ in~\eqref{eq:reference-integrand} gives
		\begin{equation*}
			Z_{\rm far}=\sum_{k=-H}^H\int_{-11}^{11}K_k(s)\,ds .\qedhere
		\end{equation*}
	\end{proof}
	
	For real $(k,s)\in[-H,H]\times[-11,11]$, define the tuple
	\begin{equation}\label{eq:far-state-data}
		\big((v_i(k,s),z_i(k,s),\partial_s z_i(k,s))_{i=1,2},\
		\nabla_v F(z_1(k,s),\partial_s z_1(k,s)),\ \nu'(E(0)),\ \pi,\ t_0\big).
	\end{equation}
	\begin{technicallemma}\label{lm:far-state-data}
		Given $I_{\rm grid}$ and $(\widetilde m_i,\widetilde x_i(0),\dot{\widetilde x}_i(0))_{i=1,2}$, one can compute in polynomial bit time a sign formula defining a relation between $(k,s)\in\mathbb R^2$ and real tuples. For every $(k,s)\in[-H,H]\times[-11,11]$, the set of tuples related to $(k,s)$, called the fiber, contains~\eqref{eq:far-state-data}, and each of its points differs from~\eqref{eq:far-state-data} by at most $PH^{-4}$ in each coordinate and by at most $H^{-4}$ in the coordinates $\pi$ and $t_0$.
	\end{technicallemma}
	\begin{proof}
		Fix real $(k,s)\in[-H,H]\times[-11,11]$ and take $\kappa=1+\widetilde m_1$ in~\eqref{eq:time-gradient}. For $i\in\{1,2\}$, let $f_i^\circ,u_i^\circ\in(0,\pi)$ be the values of $f$ and $u$ for $y_i$ at $\arg y_i=\pi/2$ given by Claim~\ref{cl:ray-branch}.
		The values $u$ and $f$ for $y_i$ at $\arg y_i=v_i(k,s)$, continuous in $\arg y_i$ from $u_i^\circ,f_i^\circ$ at $\arg y_i=\pi/2$, satisfy
		\begin{equation*}
			u-e_i\sin u=M_i(v_i(k,s))+u_i^\circ-e_i\sin u_i^\circ.
		\end{equation*}
		By~\eqref{eq:kepler-lift},
		\begin{equation*}
			\sqrt{1-e_i\cos u}\,n(f/2)=(\sqrt{1-e_i}\cos(u/2),\sqrt{1+e_i}\sin(u/2)).
		\end{equation*}
		Here
		\begin{equation*}
			|f-u|\le\pi.
		\end{equation*}
		Also,
		\begin{equation*}
			v_i(k,s)=\pi/2+f-f_i^\circ .
		\end{equation*}
		By definition,
		\begin{equation*}
			z_i(k,s)=r_i(v_i)n(v_i).
		\end{equation*}
		Since $\partial_sv_i=L_i^0/r_i(v_i)^2$ by~\eqref{eq:offset-clocks} and~\eqref{eq:reference-clocks},
		\begin{equation*}
			\partial_s z_i(k,s)=-L_i^0(1/r_i)'(v_i)n(v_i)+(L_i^0/r_i(v_i))n'(v_i).
		\end{equation*}
		Let $c$ be a constant that is not given as a rational number and occurs in the six displays at the start of this proof, in~\eqref{eq:time-gradient} or in~\eqref{eq:far-state-data}. By~\eqref{eq:kepler-eval}, the formulas of Appendix~\ref{app:kepler} and Lemma~\ref{cl:time-angular-output}, compute a dyadic $\widehat c$ with $|\widehat c-c|\le 2^{-(4\log_2 H+2)}$. In the relation, $c$ is represented by one real variable
		\[
		\widetilde c\in[\widehat c-H^{-4}/4,\widehat c+H^{-4}/4]
		\]
		used for every occurrence of $c$. Thus,
		\begin{equation}\label{eq:shared-dyadic-constant}
			|\widetilde c-c|\le|\widetilde c-\widehat c|+|\widehat c-c|
			\le H^{-4}/4+2^{-(4\log_2 H+2)}=H^{-4}/2 .
		\end{equation}
		Constrain each variable representing an eccentricity to $[0,1)$. Define
		\[
		m_{\rm T}=\min\{j\in\mathbb N:27^{j+1}H^4\le(j+1)!\}.
		\]
		For $\chi\in\{\sin,\cos\}$ each $\chi(a)$ is represented in the relation by a variable $y$ with $(a,y)\in[-27,27]\times[-1,1]$ satisfying
		\[
		\left|y-\sum_{j=0}^{m_{\rm T}}\frac{\chi^{(j)}(0)}{j!}\,a^j\right|\le H^{-4}.
		\]
		Since $0<u_i^\circ,f_i^\circ<\pi$ and $0<e_i<1$, monotonicity of $u-e_i\sin u$ gives $0<u_i^\circ-e_i\sin u_i^\circ<\pi$. For $|s|\le11$, $|k|\le H$ and $H\ge64$, equation~\eqref{eq:offset-clocks} gives
		\begin{equation*}
			|u|\le1+11(1+1/64)+2\pi(1+1/192)+\pi<22.
		\end{equation*}
		Since $|f-u|\le\pi$ and $|\pi/2-f_i^\circ|<\pi/2$,
		\begin{equation*}
			\max\{|f|,|v_i|\}\le |u|+3\pi/2<27 .
		\end{equation*}
		
		For $j=4\log_2H=4bs_b^2>162$, $\log(j!)\ge\int_1^j\log t\,dt=j\log j-j+1$. Hence,
		\begin{equation}\label{eq:taylor-degree}
			27^j/j!<(27\mathrm e/j)^j<2^{-j}=H^{-4}
			\implies m_{\rm T}\le j-1 .
		\end{equation}
		For a quantity $A$ occurring in the six displays at the start of this proof, in~\eqref{eq:time-gradient} or in~\eqref{eq:far-state-data}, $\widetilde A$ denotes the value of the variable representing $A$ in a solution of the constraints that define the relation at $(k,s)$; such values are called feasible.
		\begin{proofclaim}\label{cl:feasible-anomalies}$|u-\widetilde u|+|f-\widetilde f|\le PH^{-4}$.\end{proofclaim}
		\begin{claimproof}
			For feasible $(\widetilde a,\widetilde y)$ corresponding to $(a,\chi(a))$, the constraint on $y$, Taylor's theorem and $|\chi'|\le1$ give
			\begin{equation}\label{eq:feasible-trig-value}
				|\widetilde y-\chi(a)|\le H^{-4}+27^{m_{\rm T}+1}/(m_{\rm T}+1)!+|\widetilde a-a|
				\le 2H^{-4}+|\widetilde a-a|.
			\end{equation}
			For $\chi=\sin$, $|\widetilde e_i|\le1$ and~\eqref{eq:shared-dyadic-constant} give $|\widetilde e_i\widetilde y-e_i\sin a|\le 3H^{-4}+|\widetilde a-a|$. Apply this with $a=\widetilde a=\widetilde u$, and with $a=u_i^\circ$, where $|\widetilde u_i^\circ-u_i^\circ|\le H^{-4}$ by~\eqref{eq:shared-dyadic-constant}. By~\eqref{eq:offset-clocks},
			\begin{equation*}
				|\widetilde u-e_i\sin\widetilde u-(u-e_i\sin u)|
				\le (3+4+1)H^{-4}+2(|k|+1/3)H^{-5}<11H^{-4}.
			\end{equation*}
			By Claim~\ref{cl:inverse-anomaly},
			\begin{equation*}
				|u-\widetilde u|\le 11H^{-4}/(1-e_i)\le PH^{-4}.
			\end{equation*}
			In~\eqref{eq:kepler-lift} every number $a$ under a square root is at least $1-e_i$. By~\eqref{eq:feasible-trig-value} its feasible value $\widetilde a$ satisfies $|a-\widetilde a|\le P H^{-4}<(1-e_i)/2$. Thus, $\sqrt{\widetilde a}\ge\sqrt{(1-e_i)/2}$ and $|\sqrt{\widetilde a}-\sqrt a|\le |a-\widetilde a|/\sqrt{1-e_i}$. Substituting in the first line of~\eqref{eq:kepler-lift} gives
			\begin{subequations}\label{eq:time-feasible}
				\begin{equation}
					\|n(\widetilde f/2)-n(f/2)\|\le P\big(|\widetilde u-u|+H^{-4}\big)\le PH^{-4}.
				\end{equation}
				The constraint $|\widetilde f-\widetilde u|\le\widetilde\pi$ and $|\widetilde\pi-\pi|\le H^{-4}$ give
				\begin{equation}
					|\widetilde f-f|\le|\widetilde f-\widetilde u|+|\widetilde u-u|+|u-f|<3\pi .
				\end{equation}
			\end{subequations}
			By~\eqref{eq:angular-chord} applied to $n(\widetilde f/2)$ and $n(f/2)$, and by~\eqref{eq:time-feasible},
			\begin{subequations}\label{eq:feasible-lift-index}
				\begin{equation}
					\min_{j\in\mathbb Z}|\widetilde f-f-4\pi j|\le\pi\|n(\widetilde f/2)-n(f/2)\|\le PH^{-4}.
				\end{equation}
				For $j\ne0$,
				\begin{equation}
					|\widetilde f-f-4\pi j|\ge4\pi|j|-|\widetilde f-f|>\pi>PH^{-4}.
				\end{equation}
			\end{subequations}
			Thus, $j=0$ attains the minimum in~\eqref{eq:feasible-lift-index}.
		\end{claimproof}
		Let $a$ be a coordinate of $z_i$, of $\partial_s z_i$, or of $\nabla_vF(z_1,\partial_sz_1)$ given by~\eqref{eq:time-gradient}, and let $\widetilde a$ be a feasible value of it.
		\begin{proofclaim}\label{cl:feasible-state}$|\widetilde a-a|\le PH^{-4}$.\end{proofclaim}
		\begin{claimproof}
			At $(x,v)=(z_1,\partial_s z_1)$, $x\times v=h$ and $\mathcal E_\kappa(x,v)=-1/2-H^{-6}/\|x\|$. Apply~\eqref{eq:kepler-vector} to $(x,v/\sqrt\kappa)$. Since $1<\kappa=1+H^{-6}<2$ and $\|x\|^{-1}\le4h^{-2}\le4H$ by~\eqref{eq:reference-radius-speed},
			\begin{subequations}\label{eq:feasible-denominators}
				\begin{equation}
					h^2/4\le 1-e^2=\frac{h^2}{\kappa^2}\left(1+\frac{2H^{-6}}{\|x\|}\right)\le h^2(1+8H^{-5})<2h^2.
				\end{equation}
				Hence $e>1/2$ and, for every unit vector $b$,
				\begin{equation}
					1+e_{\rm vec}\cdot b\ge 1-e=(1-e^2)/(1+e)\ge h^2/8.
				\end{equation}
			\end{subequations}
			For $y_1$ and $y_2$, $1-e_i\cos u\ge1-e_i=\min_t\|y_i(t)\|/a_i\ge h^2/4$. Choose $C>0$ so that $K=H^{C/s_b}$ bounds the absolute values of all operands and of all reciprocals taken, as required in Claim~\ref{cl:finite-expression}, and so that the differences between feasible and exact inputs, bounded in Claim~\ref{cl:feasible-anomalies} and~\eqref{eq:shared-dyadic-constant}, are at most $KH^{-4}$. This is possible by~\eqref{eq:feasible-denominators} and $h^{-1}\le\xi^{-2}$. If $j$ is the fixed number of operations, $4\le H^{1/s_b}$ gives
			\begin{subequations}\label{eq:feasible-coordinate-precision}
				\begin{equation}
					(4K^2)^{j+1}KH^{-4}\le H^{-4+((2j+3)C+j+1)/s_b}=o(1).
				\end{equation}
				Claim~\ref{cl:finite-expression} therefore gives
				\begin{equation}
					|\widetilde a-a|\le (4K^2)^jKH^{-4}\le H^{-4+((2j+1)C+j)/s_b}.\qedhere
				\end{equation}
			\end{subequations}
		\end{claimproof}
		Multiply each Taylor polynomial by $m_{\rm T}!$. Its coefficient of $a^j$ is the integer $\chi^{(j)}(0)m_{\rm T}!/j!$, of modulus at most $m_{\rm T}!$. Thus, the degree and coefficient bit lengths are bounded by
		\[
		\max\{m_{\rm T},\,1+\log_2(m_{\rm T}!)\}\le1+m_{\rm T}\log_2(m_{\rm T}+1).
		\]
		Square roots and quotients in the six displays at the start of this proof and in~\eqref{eq:time-gradient} are expressed by polynomial conditions:
		\begin{subequations}\label{eq:fiber-operations}
			\begin{equation}
				b=\sqrt a\iff b\ge0\ \land\ b^2=a\quad (a\ge0).
			\end{equation}
			For $d\ne0$,
			\begin{equation}
				b=a/d\iff bd=a .
			\end{equation}
		\end{subequations}
		By Lemma~\ref{cl:orb-algebra}, the fixed number of auxiliary variables introduced by~\eqref{eq:fiber-operations} is eliminated in polynomial time. The tuple~\eqref{eq:far-state-data} is feasible: the exact values satisfy all constraints, in particular those on $y$ by Taylor's theorem and the definition of $m_{\rm T}$. Claim~\ref{cl:feasible-state} bounds the coordinates of $z_i$, $\partial_sz_i$ and $\nabla_vF(z_1,\partial_sz_1)$. For $v_i$, Claim~\ref{cl:feasible-anomalies} and~\eqref{eq:shared-dyadic-constant} give
		\begin{subequations}\label{eq:fiber-coordinate-result}
			\begin{equation}
				|\widetilde v_i-v_i|\le|\widetilde\pi-\pi|/2+|\widetilde f-f|+|\widetilde f_i^\circ-f_i^\circ|\le PH^{-4}.
			\end{equation}
			By~\eqref{eq:shared-dyadic-constant},
			\begin{equation}
				\max\{|\widetilde\pi-\pi|,|\widetilde t_0-t_0|,|\widetilde{\nu'}-\nu'(E(0))|\}\le H^{-4}.\qedhere
			\end{equation}
		\end{subequations}
	\end{proof}
	
	\begin{technicallemma}\label{lm:far-graph}
		Given $I_{\rm grid}$ and $(\widetilde m_i,\widetilde x_i(0),\dot{\widetilde x}_i(0))_{i=1,2}$, one can compute, in polynomial bit time, a sign formula defining the graph of a function $G:[-H,H]\times[-11,11]\to[-H^{-3/2},H^{-3/2}]$ satisfying
		\[
		\left|\sum_{k=-H}^H\int_{-11}^{11}G(k,s)\,ds-Z_{\rm far}\right|<H^{-4}/8 .
		\]
	\end{technicallemma}
	\begin{proof}
		At each point of the fiber over $(k,s)$ of the relation of Lemma~\ref{lm:far-state-data}, evaluate the definition of $K_k(s)$ in~\eqref{eq:reduced-integrand}, including its conditions $k^{10}>H^9$, $|v_1-v_2|\le\pi$ and $0\le1+s\le t_0$, with feasible values in place of exact ones. The result is called a feasible output. It is $0$ when the conditions give $0$; otherwise require $\min(\|\widetilde z_1-\widetilde z_2\|,\|\widetilde z_2\|)>0$, so that $g$ is defined.
		\par Define $a=2^{-\lceil(3/2)\log_2 H\rceil}$, so $H^{-3/2}/2<a\le H^{-3/2}$. At fixed $(k,s)$ let $y$ range over the feasible outputs of~\eqref{eq:reduced-integrand}. Define
		\begin{equation}\label{eq:clipped-integrand-fiber}
			S=\{a\}\cup\bigcup_y\{\max(-a,\min(y,a))\}\subseteq[-a,a].
		\end{equation}
		For $G(k,s)=\inf S$, $a\in S$ gives
		\[
		z=G(k,s)\iff(\forall y\in S,\ z\le y)\ \land\ (\forall t>0,\ \exists y\in S,\ y<z+t).
		\]
		With~\eqref{eq:clipped-integrand-fiber} substituted for both occurrences of $S$, this is a sign formula in a fixed number of variables, so Lemma~\ref{cl:orb-algebra} gives the graph of $G$ in polynomial time.
		Fix an integer $k$ with $H^{9/10}<|k|\le H$. Choose $P$ with $P\ge\sup_v M_1'(v)=\sup_v r_1(v)^2/h$ and such that, by Lemma~\ref{lm:far-state-data}, the feasible values of $v_1-v_2\pm\pi$ and of $t_0$ differ from the exact ones by at most $PH^{-4}$. Set
		\[
		B_k=\{s\in[-11,11]:
		\min(\big||v_1(k,s)-v_2(k,s)|-\pi\big|,\,|1+s|,\,|1+s-t_0|)\le PH^{-4}\}.
		\]
		\begin{proofclaim}\label{cl:boundary-measure}$\int_{B_k}ds\le4P^2H^{-4}+4PH^{-4}$.\end{proofclaim}
		\begin{claimproof}
			Let $f(s)=v_1(k,s)-v_2(k,s)$ and $\varepsilon=PH^{-4}$. By~\eqref{eq:offset-clocks},
			\[
			f'=1/M_1'(v_1)+(1+H^{-1})/M_2'(v_2)\ge1/P.
			\]
			For $u<v$ and $c\in\{-\pi,\pi\}$,
			\begin{equation}\label{eq:boundary-band-length}
				|f(u)-c|,|f(v)-c|\le\varepsilon\ \implies\
				(v-u)/P\le f(v)-f(u)\le2\varepsilon .
			\end{equation}
			The sets $\{s:|1+s|\le\varepsilon\}$ and $\{s:|1+s-t_0|\le\varepsilon\}$ have length $2\varepsilon$ each. With~\eqref{eq:boundary-band-length} for $c=\pm\pi$,
			\[
			\int_{B_k}ds\le 2(2P\varepsilon)+2(2\varepsilon)=4P^2H^{-4}+4PH^{-4}.\qedhere
			\]
		\end{claimproof}
		For the same $k$, define $x(s)=z_1(k,s)-z_2(k,s)$ for $|s|\le11$. By~\eqref{eq:time-cuts}, $x(s)=y_1(t)-y_2(t)$ for $t=1+2\pi(H\ell+k)+s$, and $t\in I_{(2H+1)\ell+2k}(y)$ when $|v_1(k,s)-v_2(k,s)|\le\pi$. Claim~\ref{cl:far-clearance} and $d_{\min}^{-1}\le PH^{6/5}$ then give $\|x(s)\|\ge H^{-6/5}/P$, and~\eqref{eq:far-moment} gives, for $j=2,3$,
		\begin{equation}\label{eq:time-model-error}
			\int_{\{|v_1(k,s)-v_2(k,s)|\le\pi,\ |s|\le11\}}\|x(s)\|^{-j}\,ds
			\le PH^{6(j-1)/5}.
		\end{equation}
		\begin{proofclaim}\label{cl:far-cap}$|K_k(s)|\le a\quad (|s|\le11)$.\end{proofclaim}
		\begin{claimproof}
			If $|v_1-v_2|>\pi$, \eqref{eq:reduced-integrand} is zero. Otherwise $|w|,|t_0-1-s|\le PH$. By Claim~\ref{cl:phase-differential} and~\eqref{eq:reference-integrand},
			\begin{subequations}\label{eq:far-capped-force}
				\begin{equation}
					|K_k(s)|\le (B+1)\widetilde m_2 PH\big(\|x(s)\|^{-2}+\|z_2(k,s)\|^{-2}\big).
				\end{equation}
				Since $B+1\le2^{b+1}$, $\widetilde m_2\le PH^{-5}$ and $\|x(s)\|^{-1}\le PH^{6/5}$,
				\begin{equation}
					|K_k(s)|\le PH^{-4}(1+PH^{12/5})\le 2P^2H^{-8/5}
					\le H^{-31/20}\le H^{-3/2}/2<a .
				\end{equation}
			\end{subequations}
			Indeed $s_b\ge80C$ gives $P^2\le H^{1/40}$. Also $H\ge2^{40}$ gives $2\le H^{1/40}$ and $2\le H^{1/20}$.
		\end{claimproof}
		\begin{proofclaim}\label{cl:far-good-integral}$\int_{[-11,11]\setminus B_k}|G(k,s)-K_k(s)|\,ds\le PH^{-28/5}$.\end{proofclaim}
		\begin{claimproof}
			For $s\notin B_k$, let $b$ be any of the three numbers $|v_1-v_2|-\pi$, $1+s$ and $1+s-t_0$, whose signs decide the conditions in~\eqref{eq:reduced-integrand}. For a feasible value $\widetilde b$, Lemma~\ref{lm:far-state-data} gives
			\begin{equation}\label{eq:far-switch-signs}
				|b|>PH^{-4}\ge|\widetilde b-b|\ \implies\
				b\widetilde b\ge |b|(|b|-|\widetilde b-b|)>0 .
			\end{equation}
			By~\eqref{eq:far-switch-signs}, the conditions $|v_1-v_2|\le\pi$ and $0\le1+s\le t_0$ hold for the feasible values exactly when they hold for the exact ones. If $|v_1-v_2|>\pi$, then $G=K_k=0$. Otherwise the feasible value $\widetilde x$ of $x(s)$ satisfies $\|\widetilde x-x(s)\|\le PH^{-4}<\|x(s)\|/2$. Equation~\eqref{eq:gravity-difference} gives
			\[
			\|g(\widetilde x)-g(x(s))\|\le 16PH^{-4}/\|x(s)\|^3.
			\]
			By~\eqref{eq:reference-radius-speed}, $\|z_2(k,s)\|^{-1}\le2h^{-2}+2d$. Thus, $\|g(z_2)\|+\|Dg(z_2)\|\le\|z_2\|^{-2}+2\|z_2\|^{-3}\le P$. In~\eqref{eq:reduced-integrand} the arguments $w$ and $t_0-1-s$  depend affinely on $t_0$ and $\pi$. For the feasible value $\widetilde w$ of $w$, Lemma~\ref{lm:far-state-data} gives
			\[
			|\widetilde w-w|\le H^{-4}(1+2|k|+H|B-1+2[k<0]|)\le PH^{-3}.
			\]
			In~\eqref{eq:reference-integrand}, define $c=\nu'(E(0))w\,\partial_s z_1+\nabla_v F(z_1,\partial_s z_1)$. Use tildes for feasible values. Then $\|c\|\le PH$ and $\|\widetilde c-c\|\le PH^{-4}(1+|w|)+P|\widetilde w-w|\le PH^{-3}$. For $b=g(z_1-z_2)+g(z_2)$ and its feasible value $\widetilde b$ use
			\begin{equation}\label{eq:far-product-split}
				\widetilde c\cdot\widetilde b-c\cdot b
				=(\widetilde c-c)\cdot b+\widetilde c\cdot(\widetilde b-b).
			\end{equation}
			By~\eqref{eq:far-product-split}, every feasible output $y$ satisfies
			\begin{align*}
				|y-K_k(s)|&\le (B+1)\widetilde m_2
				\left[PH^{-3}(1+\|x(s)\|^{-2})+PH\cdot PH^{-4}(1+\|x(s)\|^{-3})\right]\\
				&\le PH^{-8}\big(1+\|x(s)\|^{-2}+\|x(s)\|^{-3}\big).
			\end{align*}
			The value $K_k(s)$ is a feasible output, since the tuple~\eqref{eq:far-state-data} is feasible by Lemma~\ref{lm:far-state-data}. By Claim~\ref{cl:far-cap}, $|K_k(s)|\le a$. Thus, $K_k(s)\in S$ and $\max(-a,\min(y,a))\ge\min(y,K_k(s))\ge K_k(s)-|y-K_k(s)|$ for every feasible output $y$. Hence,
			\begin{equation}\label{eq:far-projected-envelope}
				K_k(s)-PH^{-8}(1+\|x(s)\|^{-2}+\|x(s)\|^{-3})\le\inf S\le K_k(s).
			\end{equation}
			Integrate~\eqref{eq:far-projected-envelope} over the $s\in[-11,11]\setminus B_k$ with $|v_1-v_2|\le\pi$; for the other $s\in[-11,11]\setminus B_k$, $G=K_k=0$. By~\eqref{eq:time-model-error},
			\begin{equation}\label{eq:far-good-sector-integral}
				\int_{[-11,11]\setminus B_k}|G(k,s)-K_k(s)|\,ds
				\le PH^{-8}\big(22+PH^{6/5}+PH^{12/5}\big)\le PH^{-28/5}.\qedhere
			\end{equation}
		\end{claimproof}
		If $k^{10}\le H^9$, the only feasible output is $0$, so $G(k,s)=\inf\{0,a\}=0=K_k(s)$. Otherwise $|G-K_k|\le2a\le2H^{-3/2}$ on $B_k$ by Claim~\ref{cl:far-cap} and $G(k,s)\in[-a,a]$. Lemma~\ref{cl:far-periods} and Claims~\ref{cl:boundary-measure} and~\ref{cl:far-good-integral} give
		\[
		H^4\left|\sum_{k=-H}^H\int_{-11}^{11}G(k,s)\,ds-Z_{\rm far}\right|
		\le3PH^{-3/5}+24(P^2+P)H^{-1/2}.
		\]
		Take $s_b\ge10C$ for a common $P=\xi^{-C}\ge1$. Since $P\le H^{1/10}$ and $H\ge2^{40}$, the right side is at most $3\cdot2^{-20}+48\cdot2^{-12}<1/8$.
	\end{proof}
	
	\begin{technicallemma}\label{cl:orb-time}
		Given $I_{\rm grid}$, $(\alpha,\beta,\gamma)=T_{\rm grid}(I_{\rm grid})$ and $(\widetilde m_i,\widetilde x_i(0),\dot{\widetilde x}_i(0))_{i=1,2}$, one can compute $t_\ast\in H^{-4}\mathbb Z$ approximating $t_0-\omega_1 Z_{\rm far}/(\nu(E(0))(\omega_1-\omega_2))$ with absolute error at most $H^{-4}$ in polynomial bit time.
	\end{technicallemma}
	\begin{proof}
		Apply Lemma~\ref{cl:orb-sum} to $G$ from Lemma~\ref{lm:far-graph} with $q=4\log_2H+4$. Denote its rational output by $\widehat Z$.
		\begin{proofclaim}\label{cl:time-far-output}$|\widehat Z|<1$ and $|\widehat Z-Z_{\rm far}|\le3H^{-4}/16$.\end{proofclaim}
		\begin{claimproof}
			By Lemmas~\ref{cl:orb-sum} and~\ref{lm:far-graph},
			\begin{subequations}\label{eq:far-output-magnitude}
				\begin{equation}
					|\widehat Z-Z_{\rm far}|
					\le 2^{-(4\log_2H+4)}+H^{-4}/8=3H^{-4}/16.
				\end{equation}
				There are $2H+1$ integrals of length $22$, and $\|G\|_\infty\le H^{-3/2}$. Thus,
				\begin{equation}
					|\widehat Z|\le22(2H+1)H^{-3/2}+H^{-4}/16<1.\qedhere
				\end{equation}
			\end{subequations}
		\end{claimproof}
		Define $c=\omega_1/(\nu(E(0))(\omega_1-\omega_2))$. Obtain $\widehat t_0,\widehat\omega_i$ from Lemma~\ref{cl:time-angular-output} and compute an approximation $\widehat\nu$ of $\nu(E(0))$ by the square-root bisection of Appendix~\ref{app:kepler} and Claim~\ref{cl:finite-expression}, each to error $H^{-6}$. Set $\widehat c\leftarrow\widehat\omega_1/(\widehat\nu(\widehat\omega_1-\widehat\omega_2))$.
		\begin{proofclaim}\label{cl:time-coefficient-output}$|\widehat t_0-t_0|+|\widehat c-c|<H^{-5}$.\end{proofclaim}
		\begin{claimproof}
			By the definition of $\omega_i$, $|X_i(0)\times\dot X_i(0)|\ge h/2$ and $\|Y_i^0\|\le8$, $\min(\omega_1,-\omega_2)\ge (h/2)/8^2=h/128$. For $(x,y,z)$ on the segment joining $(\omega_1,\omega_2,\nu(E(0)))$ to $(\widehat\omega_1,\widehat\omega_2,\widehat\nu)$,~\eqref{eq:terminal-energy} gives
			\[
			\min(x,-y)\ge h/128-H^{-6}\ge h/256,\quad z\ge3/4-H^{-6}\ge1/2 .
			\]
			For $x/(z(x-y))$ with $x-y\ge h/128$,
			\[
			\left\|\nabla\frac{x}{z(x-y)}\right\|_1=\frac{-y+x}{z(x-y)^2}+\frac{x}{z^2(x-y)}
			\le 256/h+4 .
			\]
			The mean-value inequality and $h^{-1}\le\sqrt H$ give
			\begin{equation}\label{eq:correction-coefficient-error}
				H^{-6}+(256/h+4)H^{-6}
				\le H^{-5}(5/H+256/\sqrt H)<H^{-5}.\qedhere
			\end{equation}
		\end{claimproof}
		Set $t_\ast=H^{-4}\lceil H^4(\widehat t_0-\widehat c\,\widehat Z)-1/2\rceil$. By~\eqref{eq:terminal-energy} and $\omega_1>0>\omega_2$, $0<c<4/3$. Claims~\ref{cl:time-far-output} and~\ref{cl:time-coefficient-output} give
		\begin{equation}
			|t_\ast-(t_0-cZ_{\rm far})|\le H^{-4}/2+|\widehat t_0-t_0|+|\widehat c-c|\,|\widehat Z|+c|\widehat Z-Z_{\rm far}|
			\le(3/4+H^{-1})H^{-4}<H^{-4}.\qedhere
		\end{equation}
	\end{proof}
	
	\subsection[Proof of Lemma~\ref*{lm:retrograde}]{Proof of Lemma~\ref{lm:retrograde}}\label{app:longitude}
	Let $t_\ast$ be the dyadic approximation with error $H^{-4}$ to $t_0-\omega_1Z_{\rm far}/(\nu(E(0))(\omega_1-\omega_2))$ by Lemma~\ref{cl:orb-time}.
	For $t\in\operatorname{dom}\psi_X$, define $\Delta(t)=\psi_X(t)-2\pi(2H+1)B$. If $a_{(2H+1)B+1}<\infty$, then, since $\psi_X$ is increasing and $\psi_X(a_j)=(2j-1)\pi$,
	\begin{equation}\label{eq:observation-angle-domain}
		\Delta\big([a_{(2H+1)B},a_{(2H+1)B+1}]\big)=[-\pi,\pi].
	\end{equation}
	
	If $t_0\in\operatorname{dom}\psi_X$, define $\delta_i=\arg X_i(t_0)-\arg Y_i^0(t_0)$ for $i=1,2$, where $\arg X_i$ and $\arg Y_i^0$ are continuous in $t$ and equal at $t=0$. Then $\Delta(t_0)=\delta_1-\delta_2$. By Lemma~\ref{lm:independent-clocks} and $\psi^0(t_0)=2\pi(2H+1)B$,
	\[
	(\arg Y_1^0(t_0),\arg Y_2^0(t_0))=(\vartheta,\vartheta)+2\pi B(H,-H-1).
	\]
	\begin{technicallemma}\label{lm:retrograde}
		Suppose $a_{(2H+1)B+1}<\infty$ and each integer $0\le j\le(2H+1)B$ satisfies~\eqref{eq:prefix-hypothesis}. Then $|\delta_2|\le P\widetilde m_1H^2\le PH^{-4}$.
	\end{technicallemma}
	\begin{proof}
		For every $t\in[0,a_{(2H+1)B+1}]$,~\eqref{eq:prefix-state} gives
		\[
		\left\|\left(X_2,\frac{\dot X_2}{\sqrt{1+\widetilde m_2}}\right)-(y_2,\dot y_2)\right\|
		\le PH^{-2}+\widetilde m_2\|\dot X_2\|\le PH^{-2}.
		\]
		Since $(y_2,\dot y_2)$ satisfies~\eqref{eq:segment-entry}, Lemma~\ref{lm:state-segment} shows that the state $(X_2,\dot X_2/\sqrt{1+\widetilde m_2})$ satisfies~\eqref{eq:segment-outer} for every such $t$.
		For a state $(x,v)$ with $L=x\times v<0$ and $\mathcal E_{\kappa_2}(x,v)<0$ define $r(u)=\rho(u;x,v/\sqrt{\kappa_2})$. For $E<0$ set $\nu_2(E)=(-2E)^{3/2}/\kappa_2$. Define
		\[
		F_2(x,v)=\frac{\nu_2(\|v\|^2/2-(1+\widetilde m_2)/\|x\|)}{L}\int_\vartheta^{\arg x}r(u)^2\,du .
		\]
		Let $F_2(t)=F_2(X_2(t),\dot X_2(t))$ and $F_2^0(t)=F_2(Y_2^0(t),\dot Y_2^0(t))$, with $\arg X_2$ and $\arg Y_2^0$ continuous in $t$ and equal at $t=0$. Along a solution $z$ of $\ddot z=-\kappa_2g(z)$, \eqref{eq:kepler-parameter-rate} and $(d/dt)\arg z=L/\|z\|^2$ give $dF_2/dt=\nu_2(E_2)$. The chain rule and~\eqref{eq:retrograde-force} give
		\begin{equation}\label{eq:retrograde-phase-rate}
			\dot F_2(t)-\nu_2(E_2(t))
			=\widetilde m_1\,\nabla_vF_2(X_2(t),\dot X_2(t))\cdot\big(g(X_1(t)-X_2(t))-g(X_1(t))\big).
		\end{equation}
		\begin{proofclaim}\label{cl:retro-phase-integral}$\int_0^{t_0}|\dot F_2(t)-\nu_2(E_2(t))|\,dt\le P\widetilde m_1H^2$.\end{proofclaim}
		\begin{claimproof}
			By~\eqref{eq:whole-turn-phase}, replacing $\arg x$ by $\arg x+2\pi j$ adds $-2\pi j$ to $F_2$ when $L<0$, so $\nabla_vF_2$ does not depend on the value of $\arg x$. By~\eqref{eq:segment-outer} and Claim~\ref{cl:radius-differential}, $\|\nabla_v r(u)\|\le P$ for every $u\in\mathbb R$. Since $\|\nabla_v L\|=\|x\|$ and $\nabla_v E_2=v$,
			\begin{equation*}
				\left\|\nabla_v\frac{\nu_2 r(u)^2}{L}\right\|
				\le\frac{|\nu_2'|\|v\|r(u)^2+2\nu_2 r(u)\|\nabla_v r(u)\|}{|L|}
				+\frac{\nu_2r(u)^2\|x\|}{L^2}\le P.
			\end{equation*}
			Choosing the value of $\arg x$ nearest to $\vartheta$ and integrating over $u$ between $\vartheta$ and $\arg x$ gives
			\begin{equation*}
				\|\nabla_v F_2(x,v)\|\le P\min_{l\in\mathbb Z}|\arg x-\vartheta-2\pi l|.
			\end{equation*}
			For $0\le j\le(2H+1)B$ with $v_{k(j)}\in\mathcal N$, let $v$ be the common value modulo $2\pi$ of $\arg Y_1(0)$ and $\arg Y_2(0)$ for the $Y_i$ of $a_j$. At $\tau_j$,~\eqref{eq:passage-state} and~\eqref{eq:angular-chord} give $\min_{l\in\mathbb Z}|\arg X_2(\tau_j)-v-2\pi l|\le PH^{-2}$. By~\eqref{eq:segment-outer} for $(X_2,\dot X_2/\sqrt{\kappa_2})$, $|(\arg X_2)'|=|X_2\times\dot X_2|/\|X_2\|^2\le P$. Using~\eqref{eq:conjunction-comparison}, Claim~\ref{cl:near-lift} and~\eqref{eq:observation-clock},
			\[
			\min_{l\in\mathbb Z}|\arg X_2(t)-\vartheta-2\pi l|
			\le P|t-\tau_j|+PH^{-2}+|v_{k(j)}-\pi/2|+|\vartheta-\pi/2|
			\le P\big(|t-\tau_j|+(1+|k(j)|)/H\big).
			\]
			For any subinterval $J\subseteq[a_j,a_{j+1}]$, Claim~\ref{cl:passage-clearance} and~\eqref{eq:passage-state} give
			\begin{align*}
				\widetilde m_1\int_J|\nabla_vF_2\cdot g(X_1-X_2)|\,dt
				&\le P\widetilde m_1\left(1+\int_0^{h^5}\frac{(1+|k(j)|)/H+s}{(|D_j|+s)^2}\,ds\right)\\
				&\le P\widetilde m_1\left(1+\log(1+h^5/|D_j|)+\frac{1+|k(j)|}{H|D_j|}\right).
			\end{align*}
			For $v_{k(j)}\notin\mathcal N$ and $J\subseteq[a_j,a_{j+1}]$, $|D_j|\ge dh^4/5000$ and $\|\nabla_vF_2\|\le P$. Claim~\ref{cl:passage-clearance} and~\eqref{eq:passage-state} give
			\[
			\int_J|\nabla_vF_2\cdot g(X_1-X_2)|\,dt
			\le P\left(|J|+2\int_0^\infty(|D_j|+s)^{-2}\,ds\right)
			\le P(P+2/|D_j|)\le PH .
			\]
			On $[0,a_0]$, Claim~\ref{cl:first-opposition} gives $\min(\|X_1-X_2\|,\|X_1\|)\ge1/P$. Throughout $[0,t_0]$, 
			\[
			\|g(X_1)\|=\|X_1\|^{-2}\le P.
			\]
			Integrating~\eqref{eq:retrograde-phase-rate} over $[0,a_0]$ and over $[a_j,a_{j+1}]\cap[0,t_0]$ for $0\le j\le(2H+1)B$, and using~\eqref{eq:retro-weight}, gives
			\begin{equation}
				\int_0^{t_0}|\dot F_2(t)-\nu_2(E_2(t))|\,dt
				\le P\widetilde m_1\big(1+t_0+4BH(H+1+\log H)+PH^2\big)
				\le P\widetilde m_1H^2 .\qedhere
			\end{equation}
		\end{claimproof}
		\begin{proofclaim}\label{cl:retro-angle-phase}$|\delta_2|\le P|F_2(t_0)-F_2^0(t_0)|$.\end{proofclaim}
		\begin{claimproof}
			Since $\arg Y_2^0(t_0)=\vartheta-2\pi(H+1)B$, by~\eqref{eq:whole-turn-phase} the part from $\vartheta$ to $\arg Y_2^0(t_0)$ of the integral in $F_2$ contributes $2\pi(H+1)B$ to both $F_2(t_0)$ and $F_2^0(t_0)$, and $F_2^0(t_0)=2\pi(H+1)B$. For $(x,v)=(X_2(t_0),\dot X_2(t_0))$, $r(u+2\pi)=r(u)\ge h^2/20$, and $\nu_2(E_2(t_0))=\sqrt{\kappa_2}a^{-3/2}\ge1/8$ by~\eqref{eq:segment-outer}. Thus,
			\begin{equation}
				|F_2(t_0)-F_2^0(t_0)|=\frac{\nu_2(E_2(t_0))}{|L|}\left|\int_0^{\delta_2}r(\vartheta+v)^2\,dv\right|
				\ge\frac{h^4|\delta_2|}{3200|L|}.
			\end{equation}
			Use $|L|\le P$ and $h^{-1}\le P$.
		\end{claimproof}
		Along $Y_2^0$, $\dot F_2^0=\nu_2(E_2(0))$. For $E$ between $E_2(0)$ and $E_2(t)$, equation~\eqref{eq:segment-outer} gives
		\[
		|\nu'_2(E)|=3\sqrt{-2E}/\kappa_2\le P.
		\] Since $F_2(0)=F_2^0(0)$, integrating gives
		\[
		|F_2(t_0)-F_2^0(t_0)|
		\le P\int_0^{t_0}|E_2(t)-E_2(0)|\,dt+
		\int_0^{t_0}|\dot F_2(t)-\nu_2(E_2(t))|\,dt .
		\]
		Lemma~\ref{lm:energy-moments} for $i=2$, $p=1$, and Claims~\ref{cl:retro-phase-integral} and~\ref{cl:retro-angle-phase} give $|\delta_2|\le P\widetilde m_1H^2=PH^{-4}$, which is the lemma.
	\end{proof}
	
	\subsection[Proof of Lemma~\ref*{cl:orb-distance-linear}]{Proof of Lemma~\ref{cl:orb-distance-linear}}\label{app:distance-linear}
	Assume $a_{(2H+1)B+1}<\infty$, \eqref{eq:prefix-hypothesis} for $0\le j\le(2H+1)B$, and~\eqref{eq:energy-gap-hyp}. By Claim~\ref{cl:lifted-chord} and~\eqref{eq:independent-tracking}, $|\delta_1|\le PH^{-2}$. Along $Y_1^0$, $F$ increases at rate $\nu(E(0))$, and $\arg Y_1^0(t_0)=\vartheta+2\pi HB$; hence~\eqref{eq:whole-turn-phase} gives $F(X_1(0),\dot X_1(0))+t_0\nu(E(0))=2\pi HB$. By~\eqref{eq:prograde-phase-displacement} and~\eqref{eq:phase-from-ray}, with $L=X_1(t_0)\times\dot X_1(t_0)$ and $r$ the function in~\eqref{eq:phase-from-ray} for $(X_1(t_0),\dot X_1(t_0))$,
	\begin{equation}\label{eq:phase-angle}
		Z=\frac{\nu(E(t_0))}{L}\int_0^{\delta_1}r(\vartheta+v)^2\,dv .
	\end{equation}
	Since $|\nu(E(t_0))/L|\sup_v r(v)^2\le P$, $|Z|\le P|\delta_1|\le PH^{-2}$.
	\begin{claim}\label{cl:uncorrected-angle}$\Delta(t_0)=\omega_1Z/\nu(E(0))+O(PH^{-4})$.\end{claim}
	\begin{claimproof}
		We have $r(\vartheta+\delta_1)=\|X_1(t_0)\|$, and Claim~\ref{cl:radius-differential} for the state $(X_1(t_0),\dot X_1(t_0)/\sqrt{1+H^{-6}})$ gives $\sup|r'|\le P$. Hence, for $v$ between $0$ and $\delta_1$,
		\[
		|r(\vartheta+v)-\|Y_1^0(t_0)\||\le P|\delta_1|+\|X_1(t_0)-Y_1^0(t_0)\|\le PH^{-2}.
		\]
		At $t_0$, equation~\eqref{eq:independent-tracking} and $L=x\times\dot x$ for $x=X_1$ give $|L-\omega_1\|Y_1^0(t_0)\|^2|\le PH^{-2}$. Since $\mathcal E_{1+H^{-6}}(Y_1^0,\dot Y_1^0)=E(0)$, \eqref{eq:independent-tracking} and~\eqref{eq:terminal-energy} give $|\nu(E(t_0))-\nu(E(0))|\le PH^{-2}$. Since $|L|\ge h/2$ and $\nu(E(0))>3/4$,
		\[
		\frac{\omega_1\nu(E(t_0))r(\vartheta+v)^2}{\nu(E(0))L}
		=\frac{\omega_1(\nu(E(0))+O(PH^{-2}))(\|Y_1^0(t_0)\|^2+O(PH^{-2}))}{\nu(E(0))L}
		=1+O(PH^{-2}).
		\]
		Integrating over $v$ in~\eqref{eq:phase-angle} gives $|\omega_1Z/\nu(E(0))-\delta_1|\le PH^{-2}|\delta_1|$. By $\Delta(t_0)=\delta_1-\delta_2$ and Lemma~\ref{lm:retrograde},
		\begin{equation}
			|\Delta(t_0)-\omega_1Z/\nu(E(0))|\le|\delta_2|+PH^{-2}|\delta_1|\le PH^{-4}.\qedhere
		\end{equation}
	\end{claimproof}
	\begin{claim}\label{cl:observation-window}$(t_\ast,|t_\ast-t_0|)\in(a_{(2H+1)B},a_{(2H+1)B+1})\times[0,PH^{-2}]$.\end{claim}
	\begin{claimproof}
		Equations~\eqref{eq:phase-angle}, \eqref{eq:terminal-energy}, \eqref{eq:return-cuts} and Lemmas~\ref{cl:orb-work}, \ref{cl:orb-phase} give
		\[
		|Z_{\rm far}|\le |Z|+C t_0 A/|u_{4m+1}|\le PH^{-2}+H^{-3+o(1)}\le PH^{-2}.
		\]
		Since $0<\omega_1/(\omega_1-\omega_2)<1$, Lemma~\ref{cl:orb-time} and~\eqref{eq:observation-margin} give
		\begin{subequations}\label{eq:inside-observation-window}
			\begin{equation}
				|t_\ast-t_0|\le H^{-4}+|Z_{\rm far}|/\nu(E(0))\le PH^{-2}.
			\end{equation}
			As $P^2H^{-2}=o(1)$,
			\begin{equation}
				PH^{-2}<\pi/(2P)\le\min\{t_0-a_{(2H+1)B},a_{(2H+1)B+1}-t_0\}.\qedhere
			\end{equation}
		\end{subequations}
	\end{claimproof}
	\begin{claim}\label{cl:orb-angle}$\Delta(t_\ast)=\omega_1(Z-Z_{\rm far})/\nu(E(0))+O(PH^{-4})$.\end{claim}
	\begin{claimproof}
		Fix $i\in\{1,2\}$ and $t$ between $t_0$ and $t_\ast$. By Claim~\ref{cl:observation-window} and~\eqref{eq:observation-angle-domain}, $|t-t_0|\le PH^{-2}$ and $|\Delta(t)|\le\pi$.
		Define $(x,v)=(X_i(t),\dot X_i(t))$ and $(y,w)=(Y_i^0(t_0),\dot Y_i^0(t_0))$. By~\eqref{eq:independent-tracking},
		\begin{equation}\label{eq:nearby-angular-state}
			\|x-y\|+\|v-w\|\le PH^{-2}
			+|t-t_0|\sup_{u\in[\min(t,t_0),\max(t,t_0)]}\!
			\left(\|\dot Y_i^0(u)\|+\kappa_i/\|Y_i^0(u)\|^2\right)\le PH^{-2}.
		\end{equation}
		Expanding the square gives
		\begin{equation}\label{eq:angular-inversion-distance}
			\|x\|^2\|y\|^2\left\|\frac{x}{\|x\|^2}-\frac{y}{\|y\|^2}\right\|^2
			=\|x\|^2+\|y\|^2-2x\cdot y=\|x-y\|^2 .
		\end{equation}
		By $(\arg X_i)'=(x\times v)/\|x\|^2$, $\omega_i=(y\times w)/\|y\|^2$, \eqref{eq:nearby-angular-state} and~\eqref{eq:angular-inversion-distance},
		\begin{equation}\label{eq:angular-rate-transport}
			|(\arg X_i)'(t)-\omega_i|\le\frac{\|v\|\,\|x-y\|}{\|x\|\|y\|}+\frac{\|v-w\|}{\|y\|}\le PH^{-2},
		\end{equation}
		since $\|y\|\ge h^2/16$ (proof of Lemma~\ref{cl:time-angular-output}) and $\|x\|\ge\|y\|-PH^{-2}\ge h^2/20$ by~\eqref{eq:nearby-angular-state}. Integrating~\eqref{eq:angular-rate-transport} for $i=1,2$ gives
		\begin{equation}\label{eq:angular-integral-error}
			|\Delta(t_\ast)-\Delta(t_0)-(\omega_1-\omega_2)(t_\ast-t_0)|\le 2PH^{-2}|t_\ast-t_0|.
		\end{equation}
		By Lemma~\ref{cl:orb-time}, Claims~\ref{cl:uncorrected-angle} and~\ref{cl:observation-window}, and~\eqref{eq:angular-integral-error},
		\begin{equation}\label{eq:corrected-observation-error}
			\left|\Delta(t_\ast)-\frac{\omega_1(Z-Z_{\rm far})}{\nu(E(0))}\right|
			\le PH^{-4}+|\omega_1-\omega_2|H^{-4}+2PH^{-2}|t_\ast-t_0|\le PH^{-4}.\qedhere
		\end{equation}
	\end{claimproof}
	Define $j=(2H+1)B$ and let $t$ lie between $\tau_j$ and $t_\ast$, including the endpoints.
	\begin{claim}\label{cl:observation-rates}$\dot\Delta(t)>0$ and $(\dot X_1(t)-\dot X_2(t))/(h^2\dot\Delta(t))=(-1,1)^\top+O(h^2+P/H)$.\end{claim}
	\begin{claimproof}
		By~\eqref{eq:observation-clock} and Claim~\ref{cl:observation-window}, $|t-t_0|\le PH^{-2}$. For $v_i=\arg y_i(t)$, $i=1,2$, the bound $|(\arg y_i)'|=|L_i^0|/\|y_i\|^2\le P$ from~\eqref{eq:reference-radius-speed}, \eqref{eq:reference-observation-clock} and Claim~\ref{cl:grid-longitude} at $k=0$ give $\min_{l\in\mathbb Z}|v_i-\pi/2-2\pi l|\le P/H$.
		By the definition of $r_1$,
		\[
		r_1(v_i)=h^2/(1+\sqrt{1-h^2}\cos v_i).
		\]
		Since $\cos v_i=O(P/H)$, \eqref{eq:radial-difference} gives $r_i(v_i)/h^2=1+O(P/H)$. By the formula $\dot x=(n(u)+e_{\rm vec})^\perp/L$ before Claim~\ref{cl:reference-velocity} with $(L_1^0,e_{{\rm vec},1}^0)=(h,(\sqrt{1-h^2},0))$,
		\[
		h\boldsymbol v_1^0(v_i)=(-\sin v_i,\sqrt{1-h^2}+\cos v_i)^\top.
		\]
		By the formulas for $r_1(v_i)$ and $h\boldsymbol v_1^0(v_i)$ above, Claim~\ref{cl:reference-velocity} and~\eqref{eq:prefix-state}, uniformly for $t$ between $\tau_j$ and $t_\ast$,
		\begin{equation*}
			X_i(t)/h^2=(0,1)^\top+O(P/H).
		\end{equation*}
		Since $1-\sqrt{1-h^2}\le h^2$,
		\begin{equation*}
			h\dot X_i(t)=(-1)^{i+1}(-1,1)^\top+O(h^2+P/H).
		\end{equation*}
		By $\dot\Delta=\sum_{i=1}^2(-1)^{i+1}(X_i\times\dot X_i)/\|X_i\|^2$,
		\[
		h^3\dot\Delta(t)=\sum_{i=1}^2(-1)^{i+1}
		\frac{(X_i(t)/h^2)\times(h\dot X_i(t))}{\|X_i(t)/h^2\|^2}=2+O(h^2+P/H)>1 .
		\]
		Divide $h(\dot X_1-\dot X_2)$ by $h^3\dot\Delta(t)>1$. Then
		\begin{equation}\label{eq:vector-to-angle}
			\frac{\dot X_1-\dot X_2}{h^2\dot\Delta(t)}
			=\frac{2(-1,1)^\top+O(h^2+P/H)}{2+O(h^2+P/H)}
			=(-1,1)^\top+O(h^2+P/H).\qedhere
		\end{equation}
	\end{claimproof}
	\begin{technicallemma}\label{cl:orb-distance-linear}
		Under the hypotheses of Lemma~\ref{cl:orb-work}, $\|(X_1-X_2)(t_\ast)-h^2\Delta(t_\ast)(-1,1)^\top\|\le C(h^2+P/H)h^2|\Delta(t_\ast)|+W2^{O(b)}+PH^{-5}$.
	\end{technicallemma}
	\begin{proof}
		At $j=(2H+1)B$,~\eqref{eq:unselected-gap} gives $|D_j|\le W(1+\beta+\alpha B+\xi 2^{O(b)})+PH^{-4}\le W2^{O(b)}$. Since $Y_1(0)-Y_2(0)=D_jn(v)$,~\eqref{eq:passage-state} gives
		\begin{equation}\label{eq:observation-entry-distance}
			\|(X_1-X_2)(\tau_j)\|\le |D_j|+\sum_{i=1}^2\|X_i(\tau_j)-Y_i(0)\|
			\le W2^{O(b)}+PM(1+|\log|D_j||)\le W2^{O(b)}+PH^{-5}.
		\end{equation}
		At $\tau_j$, Lemma~\ref{cl:orb-passage} and~\eqref{eq:central-window} give $|\Delta(\tau_j)|\le\pi$. Hence,~\eqref{eq:angular-chord} gives
		\[
		|\Delta(\tau_j)|\le\pi\sum_i\|X_i(\tau_j)-Y_i(0)\|/\|Y_i(0)\|\le PH^{-5}.
		\]
		Since $\dot\Delta>0$, Claim~\ref{cl:observation-rates} gives
		\begin{equation}\label{eq:observation-integrated-rates}
			\begin{aligned}
				&\left\|\int_{\tau_j}^{t_\ast}\big(\dot X_1-\dot X_2-h^2\dot\Delta(-1,1)^\top\big)\,dt\right\|\\
				&\quad\le C(h^2+P/H)h^2\left|\int_{\tau_j}^{t_\ast}\dot\Delta(t)\,dt\right|
				= C(h^2+P/H)h^2|\Delta(t_\ast)-\Delta(\tau_j)|.
			\end{aligned}
		\end{equation}
		By~\eqref{eq:observation-entry-distance} and~\eqref{eq:observation-integrated-rates},
		\begin{align}
			&\|(X_1-X_2)(t_\ast)-h^2\Delta(t_\ast)(-1,1)^\top\|\notag\\
			&\quad\le\|(X_1-X_2)(\tau_j)\|+\sqrt2h^2|\Delta(\tau_j)|
			+C(h^2+P/H)h^2|\Delta(t_\ast)-\Delta(\tau_j)|\notag\\
			&\quad\le W2^{O(b)}+PH^{-5}+C(h^2+P/H)h^2|\Delta(t_\ast)|.\label{eq:distance-vector-remainder}\quad\text{\qedhere}
		\end{align}
	\end{proof}
	
	\section[Proof of Lemma~\ref*{est:return}]{Proof of Lemma~\ref{est:return}}\label{app:return-proof}
	Subsections~\ref{app:tracking} and~\ref{app:distance} prove Lemmas~\ref{cl:return-terminal} and~\ref{cl:return-distance}, respectively.
	\newtheorem*{returnrestatement}{Lemma~\ref*{est:return}\review{ (quantitative form)}}
	
	\subsection[Proof of Lemma~\ref*{cl:return-terminal}]{Proof of Lemma~\ref{cl:return-terminal}}\label{app:tracking}
	Fix a closed formula $\Phi$, define $n=n(\Phi)$ and $m=T_{\rm len}(\Phi)$, and take its grid from Lemma~\ref{est:grid}. Let $X_1,X_2$ be as in Subsection~\ref{app:passage}, and let $a_j,\tau_j,D_j,\mathcal S$ be as in Subsection~\ref{app:accumulation}.
	For each integer $1\le i\le4m+1$ with $a_{(2H+1)\ell_i+2k_i}<\infty$, let $u_i=D_{(2H+1)\ell_i+2k_i}/(W\xi)$ as in Subsection~\ref{app:between-cuts}. Let $P_i=(z^-,z^+)^\top$, with $z^\pm$ from~\eqref{eq:normalized-rays} at $q=(2H+1)\ell_i+2k_i$ and $\ell=\ell_i$. For a column vector $w\in\mathbb R^2$, $w^-$ and $w^+$ denote its first and second coordinates, and $w^\sigma$ for $\sigma=\pm1$ denotes $w^-$ or $w^+$ accordingly. By~\eqref{eq:grid1} and conditions 2 and 3 of Definition~\ref{def:grid}, $(3k_i+1)^2=\beta-\alpha\ell_i>2\alpha$, hence $k_i\ne0$ and $\operatorname{sgn}(k_i)=(-1)^i$, so Claim~\ref{cl:orb-read} bounds $|u_i-P_i^{(-1)^i}|$.
	
	\begin{technicallemma}\label{cl:return-terminal}
		For every $q\in\mathcal S$, $a_q<\infty$, and~\eqref{eq:prefix-hypothesis} holds for every integer $0\le j<\max\mathcal S$. Moreover, $\min_{1\le i\le4m}|u_i|>1/3$. Finally, $2^{n(7+5V(\Phi))}|u_{4m+1}|\in[1/2,5]$ and
		\[
		2^{n(7+5V(\Phi))}|u_{4m+1}|=(1+1/\theta)^{2(1-V(\Phi))}+O(2^{-n/7}).
		\]
	\end{technicallemma}
	\begin{proof}
		By~\eqref{eq:first-five-steps} and~\eqref{eq:second-five-steps}, the $i$th index $j$ for which $T_j$ is step $2$ or $4$ of~\eqref{eq:block-steps} is
		\[
		j_i=2i+\lfloor(i-1)/2\rfloor\quad(1\le i\le4m).
		\]
		In~\eqref{eq:perturbed} take $\epsilon_j=0$ for $j\in\{0,\ldots,10m\}\setminus\{1,2,j_2,\ldots,j_{4m}\}$. Here $j_1=2$, and the $j_i$ are strictly increasing since
		\[
		j_{i+1}-j_i=2+[2\mid i]\in\{2,3\}\quad(1\le i<4m).
		\]
		By $\ell_1=2$ from the quantitative form of Lemma~\ref{est:grid} and by~\eqref{eq:return-order}, $\min\mathcal S$ is $j=2(2H+1)+2k_1$.
		Since $|k_1|\le2\gamma<H$ by Claim~\ref{cl:return-clock}, $j>0$, so $0\notin\mathcal S$ and $(0,j)\cap\mathcal S=\varnothing$. Claim~\ref{cl:first-opposition} gives $a_0<\infty$. Lemma~\ref{lm:between-cuts} with $(q,q')=(0,j)$ gives $a_j<\infty$ and~\eqref{eq:prefix-hypothesis} for all $0\le k<j$.
		Define
		\[
		\epsilon_1=P_1-(-1,1-2^{-7n})^\top-\zeta_1(1,1)^\top.
		\]
		Since $\epsilon_0=0$ and $T_1$ translates by $\zeta_1(1,1)^\top$ by~\eqref{eq:first-five-steps}, \eqref{eq:block-steps} and Definition~\ref{def:translations}, recurrence~\eqref{eq:perturbed} gives
		\begin{equation}\label{eq:terminal-start}
			z_1=z_0+\zeta_1(1,1)^\top+\epsilon_1=P_1 .
		\end{equation}
		\begin{proofclaim}\label{cl:terminal-first-error}$\|\epsilon_1\|_\infty\le3\cdot2^{-14n}$.\end{proofclaim}
		\begin{claimproof}
			By Claim~\ref{cl:first-ray-values}, \eqref{eq:modified-profile} at $v=\vartheta_\sigma$ and $W^{-1}\xi^{-1}\le PH^3$,
			\[
			\frac{\left.D_*(\vartheta_\sigma)\right|_{a_0}-(r_1-r_2)(\vartheta_\sigma)+W\beta}{W\xi}
			=\begin{cases}-1-\omega\ell_0,&\sigma=-1,\\1-2^{-7n}-\omega\ell_0,&\sigma=+1\end{cases}
			+O(P/H).
			\]
			Since $[0,j)\cap\mathcal S=\varnothing$, \eqref{eq:unselected-sum} gives $\left.D_*(\vartheta_\sigma)\right|_{a_j}=\left.D_*(\vartheta_\sigma)\right|_{a_0}+S_j$, so by~\eqref{eq:normalized-rays} with $\ell=\ell_1=2$, $P_1^\sigma$ equals the left side above plus $(S_j-2W\alpha)/(W\xi)$, which is $2\omega+O(\sqrt\xi)$ by~\eqref{eq:sweep-prefix} with $(q,q')=(0,j)$. With the definition of $\epsilon_1$ and Claim~\ref{cl:return-clock},
			\begin{equation}
				\|\epsilon_1\|_\infty\le|\omega(2-\ell_0)-\zeta_1|+\sqrt{\xi}
				\le2^{-14n}+\sqrt{\xi}<3\cdot2^{-14n}.\qedhere
			\end{equation}
		\end{claimproof}
		For an integer $1\le i\le4m$ let $q<q'$ be the $i$th and $(i+1)$st elements of $\mathcal S$. Assume $a_q<\infty$,~\eqref{eq:prefix-hypothesis} for $0\le j<q$, $P_i=z_{j_i-1}$, and $\max_{0\le j<j_i}\|\epsilon_j\|_\infty\le3\cdot2^{-14n}$.
		\begin{proofclaim}\label{cl:terminal-inverse}$\big(|u_i|,\,|u_i^{-1}-1/P_i^{(-1)^i}|\big)\in(1/3,\infty)\times[0,60\cdot2^{-21n}]$.\end{proofclaim}
		\begin{claimproof}
			Apply Lemma~\ref{th:word} to the sequence $(\epsilon_0,\ldots,\epsilon_{j_i-1},0,\ldots,0)$. Since $z_{j_i-1}=P_i$, its first bound gives
			\[
			\|P_i-\bar z_{j_i-1}\|_\infty\le2^{-6n}<1/12.
			\]
			By items 1--3 of Lemma~\ref{lm:letters}, with $1/\sqrt{1+y}>2/3$ for $y\in\{\theta,1/\theta\}$, $\|P_i\|_\infty<4/3+1/12<3$ and $|P_i^{(-1)^i}|>2/3-1/12>1/2$.
			By Claim~\ref{cl:orb-read} and $P/H\le\sqrt{\xi}/2\le2^{-21n}/2$,
			\[
			|u_i-P_i^{(-1)^i}|\le3\cdot2^{-21n-1}(2\|P_i\|_\infty)+P/H\le10\cdot2^{-21n}<1/6 .
			\]
			Hence, $|u_i|>1/2-1/6=1/3$ and
			\begin{equation}
				|u_i^{-1}-1/P_i^{(-1)^i}|
				=\frac{|u_i-P_i^{(-1)^i}|}{|u_i|\,|P_i^{(-1)^i}|}
				\le 6\cdot10\cdot2^{-21n}.\qedhere
			\end{equation}
		\end{claimproof}
		Claim~\ref{cl:terminal-inverse} gives $|D_q|=W\xi|u_i|>W\xi/3>W\xi 2^{-12n-1}$. Lemma~\ref{lm:between-cuts} gives $a_{q'}<\infty$ and~\eqref{eq:prefix-hypothesis} for $0\le j<q'$. Define $\epsilon_{j_i}=P_{i+1}-T_{j_i}(P_i)-(\zeta_{i+1}-\zeta_i)(1,1)^\top$.
		\begin{proofclaim}\label{cl:terminal-step}$\|\epsilon_{j_i}\|_\infty\le3\cdot2^{-14n}$.\end{proofclaim}
		\begin{claimproof}
			Fix $\sigma\in\{-1,1\}$. Since $\mathcal S\cap[q,q')=\{q\}$, \eqref{eq:normalized-rays} at $q$ and at $q'$ and~\eqref{eq:unselected-sum} give
			\begin{subequations}\label{eq:terminal-coordinate}
				\begin{equation}
					P_{i+1}^\sigma-P_i^\sigma
					=\frac{\delta_qD_*(\vartheta_\sigma)+S_{q'}-S_q-W\alpha(\ell_{i+1}-\ell_i)}{W\xi}.
				\end{equation}
				By Claim~\ref{cl:orb-kick} for $\delta_qD_*(\vartheta_\sigma)$, by~\eqref{eq:sweep-prefix} for the remaining terms, and by $P/H\le\sqrt\xi/2$,
				\begin{equation}
					\left|P_{i+1}^\sigma-P_i^\sigma-(1+\xi\omega/\alpha)\frac{\sigma-k_i/\gamma}{2u_i}
					-\omega(\ell_{i+1}-\ell_i)\right|\le\sqrt{\xi}/2+\sqrt{\xi}/2.
				\end{equation}
				By~\eqref{eq:block-steps}, since $T_{j_i}$ is step $2$ for odd $i$ and step $4$ for even $i$,
				\begin{equation}
					(T_{j_i}(P_i)-P_i)^\sigma=(\sigma-(-1)^i)/(2P_i^{(-1)^i}).
				\end{equation}
			\end{subequations}
			Apply Claim~\ref{cl:return-clock} at $i$ and $i+1$. Then
			\begin{equation*}
				|\omega(\ell_{i+1}-\ell_i)-(\zeta_{i+1}-\zeta_i)|
				\le|\omega(\ell_{i+1}-\ell_0)-\zeta_{i+1}|+|\omega(\ell_i-\ell_0)-\zeta_i|\le2\cdot2^{-14n}.
			\end{equation*}
			By the definition of $\epsilon_{j_i}$, \eqref{eq:terminal-coordinate}, the bound $|k_i/\gamma-(-1)^i|\le3\cdot2^{-21n}$ from Claim~\ref{cl:return-clock}, and Claim~\ref{cl:terminal-inverse},
			\begin{equation*}
				\begin{aligned}
					\|\epsilon_{j_i}\|_\infty
					&\le 2\cdot2^{-14n}+\frac{3\cdot2^{-21n}+(2+3\cdot2^{-21n})\xi\omega/\alpha}{2|u_i|}
					+|u_i^{-1}-1/P_i^{(-1)^i}|+\sqrt{\xi}\\
					&\le 2\cdot2^{-14n}+\bigl(\tfrac32(3+3)+60+1\bigr)2^{-21n}<3\cdot2^{-14n}.
				\end{aligned}\qedhere
			\end{equation*}
		\end{claimproof}
		We have $\epsilon_j=0$ for all $j>j_i$ with $j<j_{i+1}$ (for $i<4m$) or $j\le10m$ (for $i=4m$), and by Definition~\ref{def:translations} the translations $T_j$ with these indices add $(\zeta_{i+1}-\zeta_i)(1,1)^\top$ in total, minus $\lambda(1,1)^\top$ when $i=4m$. With the definition of $\epsilon_{j_i}$ this gives
		\begin{equation}\label{eq:terminal-node-step}
			P_{i+1}=z_{j_i}+(\zeta_{i+1}-\zeta_i)(1,1)^\top
			=\begin{cases}
				z_{j_{i+1}-1},&i<4m,\\
				z_{10m}+\lambda(1,1)^\top,&i=4m .
			\end{cases}
		\end{equation}
		The assumptions made before Claim~\ref{cl:terminal-inverse} hold for $i=1$ by Lemma~\ref{lm:between-cuts} with $(q,q')=(0,\min\mathcal S)$, \eqref{eq:terminal-start} and Claim~\ref{cl:terminal-first-error}. If they hold for some $i<4m$, they hold for $i+1$ by Claim~\ref{cl:terminal-inverse}, Lemma~\ref{lm:between-cuts}, Claim~\ref{cl:terminal-step} and~\eqref{eq:terminal-node-step}. Hence they hold for all $1\le i\le4m$.
		By~\eqref{eq:terminal-node-step} for $i=4m$ and the definition of $a_\ast$, $P_{4m+1}^-=a_\ast(\epsilon)$ and $\|P_{4m+1}\|_\infty\le\|\bar z_{10m}\|_\infty+2^{-6n}+|\lambda|<3$ by the first bound of Lemma~\ref{th:word}, $\bar z_{10m}=(-1,1)^\top$ and $0<\lambda<1$.
		Since $k_{4m+1}<0$, Claim~\ref{cl:orb-read} gives
		\begin{subequations}\label{eq:terminal-last-error}
			\begin{equation}
				|u_{4m+1}-a_\ast(\epsilon)|\le9\cdot2^{-21n}+\sqrt{\xi}/2\le10\cdot2^{-21n}<2^{-14n}.
			\end{equation}
			By the triangle inequality and Lemma~\ref{lm:terminal},
			\begin{equation}
				\frac{|u_{4m+1}-2^{-12n}+[V(\Phi)=0](1+1/\theta)^2\cdot2^{-7n}|}{2^{-12n}}
				\le 2^{7-n/7}+2^{1-2n}\le\tfrac14 .
			\end{equation}
		\end{subequations}
		Apply $\big||x|-|y|\big|\le|x-y|$ in~\eqref{eq:terminal-last-error}. For $V(\Phi)=1$ we obtain
		\begin{equation*}
			\big|2^{12n}|u_{4m+1}|-1\big|\le2^{7-n/7}+2^{1-2n}.
		\end{equation*}
		For $V(\Phi)=0$, moving the term $2^{-12n}$ to the right side and dividing by $2^{-7n}$ gives
		\begin{equation*}
			\big|2^{7n}|u_{4m+1}|-(1+1/\theta)^2\big|\le(1+1/4)2^{-5n}.
		\end{equation*}
		Since $1<(1+1/\theta)^2<4$ and $n\ge3120$, $2^{n(7+5V(\Phi))}|u_{4m+1}|\in[1/2,5]$ in both cases.
	\end{proof}

	\subsection[Proof of Lemma~\ref*{cl:return-distance}]{Proof of Lemma~\ref{cl:return-distance}}\label{app:distance}
	\begin{technicallemma}\label{cl:return-clear}
		Inequalities~\eqref{eq:energy-gap-hyp} hold. Every integer $0\le j\le(2H+1)B$ satisfies~\eqref{eq:prefix-hypothesis}, $a_{(2H+1)B+1}<\infty$, and $\|\widetilde x_i(t)-\widetilde x_{i'}(t)\|>0$ for $1\le i<i'\le3$ and $0\le t\le a_{(2H+1)B+1}$. The time $t_\ast$ of Lemma~\ref{cl:orb-time} satisfies \mbox{$a_{(2H+1)B}<t_\ast<a_{(2H+1)B+1}$}.
	\end{technicallemma}
	\begin{proof}
		For $j=(2H+1)\ell_i+2k_i\in\mathcal S$, $D_j=W\xi u_i$. Lemma~\ref{cl:return-terminal} gives~\eqref{eq:energy-gap-hyp} and
		\begin{equation}\label{eq:terminal-passage-clearance}
			|D_j|\ge W\xi\min(1/3,2^{-12n-1})=W\xi 2^{-12n-1}.
		\end{equation}
		Set $q=\max\mathcal S$ and $q'=(2H+1)B+1$. Lemma~\ref{cl:return-terminal} gives $a_q<\infty$ and~\eqref{eq:prefix-hypothesis} for $j<q$. Since $(q,q')\cap\mathcal S=\varnothing$, by~\eqref{eq:terminal-passage-clearance}, Lemma~\ref{lm:between-cuts} gives $a_{q'}<\infty$, no collision on $[0,a_{q'}]$, and~\eqref{eq:prefix-hypothesis} for $0\le j<q'$. Claim~\ref{cl:observation-window} now gives
		\begin{equation}\label{eq:last-cut-window}
			0<a_{q'-1}<t_\ast<a_{q'}<\infty.\qedhere
		\end{equation}
	\end{proof}
	Let $\Delta$ be as in Subsection~\ref{app:longitude} and $j_*=\max\mathcal S=(2H+1)\ell_{4m+1}+2k_{4m+1}$.
	\begin{claim}\label{cl:angular-scale}$h^2|\Delta(t_\ast)|\,\xi|u_{4m+1}|/(t_0\mu H\gamma)=27/(2\pi\sqrt2)+o(1)$.\end{claim}
	\begin{claimproof}
		At $t_0$, Lemma~\ref{lm:independent-clocks} gives $\|Y_1^0(t_0)-y_1(t_0)\|\le PH^{-2}$. By~\eqref{eq:reference-observation-clock}, $\|y_1(\tau_{(2H+1)B}^0)\|=r_1(v_0)$ and $\sup_t\|\dot y_1(t)\|\le P$ from~\eqref{eq:reference-radius-speed},
		\begin{equation}\label{eq:terminal-radius-at-clock}
			\big|\|Y_1^0(t_0)\|-r_1(v_0)\big|
			\le PH^{-2}+|t_0-\tau_{(2H+1)B}^0|\sup_t\|\dot y_1(t)\|\le PH^{-2}.
		\end{equation}
		By Claim~\ref{cl:grid-longitude}, $|\cos v_0|\le|v_0-\pi/2|\le P/H$, so $r_1(v_0)/h^2=(1+\sqrt{1-h^2}\cos v_0)^{-1}=1+O(P/H)$. Along $Y_1^0$,
		\[
		\frac{d}{dt}(Y_1^0\times\dot Y_1^0)=-\kappa_1Y_1^0\times g(Y_1^0)=0,\quad
		X_1(0)\times\dot X_1(0)=h+O(PH^{-2})
		\]
		by Claim~\ref{cl:initial-state}. By the definition of $\omega_1$ and~\eqref{eq:terminal-radius-at-clock},
		\begin{equation}\label{eq:terminal-angular-rate}
			h^3\omega_1
			=\frac{Y_1^0(t_0)\times\dot Y_1^0(t_0)}{h}
			\left(\frac{h^2}{\|Y_1^0(t_0)\|}\right)^2=1+o(1).
		\end{equation}
		By~\eqref{eq:terminal-energy}, \eqref{eq:return-cuts}, Lemma~\ref{cl:orb-work}, Lemma~\ref{cl:return-terminal} and the bounds following~\eqref{eq:return-launch},
		\begin{equation*}
			t_0|\Delta E_{j_*}|\asymp t_0 A/|u_{4m+1}|=H^{-3+o(1)}.
		\end{equation*}
		Hence the error term $PH^{-4}$ of Claim~\ref{cl:orb-angle} satisfies
		\begin{equation*}
			\frac{PH^{-4}}{|\omega_1|t_0|\Delta E_{j_*}|}=H^{-1+o(1)}=o(1).
		\end{equation*}
		By Claim~\ref{cl:orb-angle}, Lemma~\ref{cl:orb-phase}, \eqref{eq:terminal-energy} and~\eqref{eq:return-cuts}, therefore,
		\begin{equation*}
			|\Delta(t_\ast)|=\left|\frac{\omega_1\nu'(E(0))}{\nu(E(0))}
			(t_0-\tau_{j_*})\Delta E_{j_*}\right|(1+o(1)).
		\end{equation*}
		With $A=\mu Hh\gamma/\xi$, equations~\eqref{eq:terminal-angular-rate}, \eqref{eq:terminal-energy}, \eqref{eq:return-cuts} and Lemma~\ref{cl:orb-work} give
		\begin{align}
			\frac{h^2|\Delta(t_\ast)|\,\xi|u_{4m+1}|}{t_0\mu H\gamma}
			&=(1+o(1))h^3|\omega_1|\,
			\frac{|\nu'(E(0))|}{\nu(E(0))}
			\frac{t_0-\tau_{j_*}}{t_0}
			\frac{|\Delta E_{j_*}u_{4m+1}|}{A}\notag\\
			&=(1+o(1))\cdot 3\cdot\tfrac12\cdot\frac{9}{\pi\sqrt2}
			=\frac{27}{2\pi\sqrt2}+o(1).\label{eq:angular-scale-factors}\quad\text{\qedhere}
		\end{align}
	\end{claimproof}
	\begin{technicallemma}\label{cl:return-distance}$\|X_1(t_\ast)-X_2(t_\ast)\|_2\,\xi|u_{4m+1}|/(t_0\mu H\gamma)=27/(2\pi)+o(1)$.\end{technicallemma}
	\begin{proof}
		By Claim~\ref{cl:angular-scale}, $h^2|\Delta(t_\ast)|=H^{-3+o(1)}$. For the term $W2^{O(b)}$ in Lemma~\ref{cl:orb-distance-linear}, the fourth equation in~\eqref{eq:return-launch}, $d\ge1/(4H)$, $t_0\ge HB$, $|u_{4m+1}|\le1$ and~\eqref{eq:scale-decay} give
		\begin{equation*}
			\frac{W2^{O(b)}\xi |u_{4m+1}|}{t_0\mu H\gamma}
			=\frac{2h(2H+1)\xi |u_{4m+1}|\,2^{O(b)}}{\pi d(\alpha+\xi\omega)t_0H\gamma}
			\le 2^{O(b)}\xi=o(1).
		\end{equation*}
		By Claim~\ref{cl:angular-scale}, the $PH^{-5}$ term in Lemma~\ref{cl:orb-distance-linear} satisfies
		\begin{equation*}
			\frac{PH^{-5}}{h^2|\Delta(t_\ast)|}=H^{-2+o(1)}=o(1).
		\end{equation*}
		By the reverse triangle inequality in Lemma~\ref{cl:orb-distance-linear}, $h^2+P/H=o(1)$ and Claim~\ref{cl:angular-scale},
		\begin{equation}\label{eq:supp-terminal-norm}
			\frac{\|X_1(t_\ast)-X_2(t_\ast)\|_2\,\xi|u_{4m+1}|}{t_0\mu H\gamma}
			=\|(-1,1)^\top\|_2\frac{h^2|\Delta(t_\ast)|\,\xi|u_{4m+1}|}{t_0\mu H\gamma}+o(1)
			=\frac{27}{2\pi}+o(1).\qedhere
		\end{equation}
	\end{proof}
	
	Fix a promised instance $\big((m_i,x_i^0,v_i^0)_{i=1}^3,T\big)$ with solution $(x_i)_{i=1}^3$. For $a,b\in\mathbb Q_{>0}$ set $y_i(t)=a x_i(bt)$ on $[0,T/b]$.
	\begin{claim}\label{cl:newton-rescaling}$(y_i)_{i=1}^3$ solves the instance $\big((a^3b^2m_i,ax_i^0,abv_i^0)_{i=1}^3,T/b\big)$.\end{claim}
	\begin{claimproof}
		Since $\dot y_i(t)=ab\dot x_i(bt)$, the initial states have the stated values. For $j\ne i$,
		\[
		\|y_j(t)-y_i(t)\|=a\|x_j(bt)-x_i(bt)\|>0.
		\]
		Substitution in~\eqref{eq:motion} gives
		\[
		\sum_{j\ne i}a^3b^2m_j\frac{y_j(t)-y_i(t)}{\|y_j(t)-y_i(t)\|^3}
		=ab^2\ddot x_i(bt)=\ddot y_i(t).\qedhere
		\]
	\end{claimproof}
	Define the positive rational
	\begin{equation}\label{eq:output-length}
		s=\frac{\xi\,2^{-9n}}{BH^2\widetilde m_2\gamma}.
	\end{equation}
	Define
	\[
	T_{\rm return}(I_{\rm grid},\alpha,\beta,\gamma)=
	\big((s^3\widetilde m_i,s\widetilde x_i(0),s\dot{\widetilde x}_i(0))_{i=1}^3,t_\ast\big).
	\]
	\begin{technicallemma}\label{lm:launch-encoding}
		Each $\widetilde m_i$ and each coordinate of $\widetilde x_i(0)$, $\dot{\widetilde x}_i(0)$, $1\le i\le3$, belongs to $H^{-6}(\mathbb Z\cap[-H^7,H^7])$, and $H^4t_\ast\in\{1,\ldots,H^6-1\}$. The quantity $\log_2H$ and the encoding lengths of $s$, $t_\ast$, $\widetilde m_i$, $\widetilde x_i(0)$, $\dot{\widetilde x}_i(0)$ are $O(n^4\log_2^2(2n))$.
	\end{technicallemma}
	\begin{proof}
		By Lemma~\ref{cl:grid-integer-output}, $b=\lceil\log_2\alpha\rceil\le Cn^4$ for some constant $C\ge1$. From $s_b\le\lceil\log_2 b\rceil$,
		\begin{equation}\label{eq:launch-denominator}
			\log_2 H=bs_b^2\le Cn^4(1+\log_2 C+4\log_2 n)^2=O(n^4\log_2^2(2n)).
		\end{equation}
		By~\eqref{eq:reference-radius-speed} and Claim~\ref{cl:initial-state}, each coordinate of $\widetilde x_i(0),\dot{\widetilde x}_i(0)$ has modulus $\le P<H$. Each $\widetilde m_i\le1$ since $\mu=H^{-5+o(1)}$ and $|\widetilde m_2-\mu|\le H^{-6}$.
		By Lemma~\ref{lm:rounded-launch}, each $\widetilde m_i$ and each coordinate of $\widetilde x_i(0),\dot{\widetilde x}_i(0)$ equals $p/H^6$ with $p\in\mathbb Z$, $|p|\le H^7$. Lemmas~\ref{cl:return-clear}, \ref{cl:orb-prefix} and~\ref{cl:orb-time} give $t_\ast=j/H^4$ with $0<j<PBH^5<H^6$. Let $\widetilde m_2=p_2/H^6$, $\gamma=u/v$ in lowest terms with $p_2,u,v\in\mathbb Z_{>0}$. Then~\eqref{eq:output-length} gives
		\begin{equation}\label{eq:length-factor-fraction}
			s=\frac{v H^4}{2^{bs_b+9n} Bp_2u} .
		\end{equation}
		Using $21n<b$, $B<2\alpha\le2^{b+1}$, $p_2\le H^6$ and $s_b\ge1$ in~\eqref{eq:length-factor-fraction} gives
		\begin{subequations}\label{eq:scale-denominator-cost}
			\begin{equation}
				\log_2(vH^4)=\log_2 v+4\log_2 H.
			\end{equation}
			For the denominator,
			\begin{equation}
				\log_2(2^{bs_b+9n}Bp_2u)\le (bs_b+9n+b+1)+6\log_2H+\log_2u
				\le10\log_2H+\log_2u .
			\end{equation}
		\end{subequations}
		Since $u,v$ have $O(n^4)$ bits by Lemma~\ref{cl:grid-integer-output}, the numerator and denominator of $s$ each have $O(\log_2H+n^4)$ bits. By~\eqref{eq:launch-denominator}, the encoding lengths of $s$, $t_\ast=j/H^4$ and of $\widetilde m_i,\widetilde x_i(0),\dot{\widetilde x}_i(0)$ are $O(n^4\log_2^2(2n))$.
	\end{proof}
	\begin{returnrestatement}
		One can choose the maps of Lemma~\ref{est:grid} and a polynomial-time map $T_{\rm return}$ so that the following distance bounds hold. For every closed formula $\Phi$, let $n=n(\Phi)$ and $m=T_{\rm len}(\Phi)$. Set $I_{\rm grid}=\bigl(1^n0,\Phi,m,\lambda\bigr)$ with $\lambda$ as in~\eqref{eq:lambda}, and let $(\alpha,\beta,\gamma)=T_{\rm grid}(I_{\rm grid})$. Then $I(\Phi,m)=T_{\mathrm{return}}(I_{\rm grid},\alpha,\beta,\gamma)=\bigl((m_i,x_i^0,v_i^0)_{i=1}^{3},t_\ast\bigr)$ is a promised instance of $O(n^4\log_2^2(2n))$ bits whose trajectories $x_i:[0,t_\ast]\to\mathbb R^2$, $1\le i\le3$, satisfy
		\begin{itemize}
			\item if $V(\Phi)=0$, then $\lVert x_1(t_\ast)-x_2(t_\ast)\rVert_2\le 8\cdot2^{-2n}$,
			\item if $V(\Phi)=1$, then $\lVert x_1(t_\ast)-x_2(t_\ast)\rVert_2\ge 26\cdot2^{3n}$.
		\end{itemize}
	\end{returnrestatement}
	\begin{proof}[Proof of Lemma~\ref{est:return}]
		Compute $\widetilde m_i,\widetilde x_i(0),\dot{\widetilde x}_i(0)$ and $t_\ast$ by Lemmas~\ref{lm:rounded-launch} and~\ref{cl:orb-time}, and $s$ by~\eqref{eq:output-length}. Let $s=u/v$ in lowest terms with $u,v\in\mathbb Z_{>0}$. By Lemma~\ref{lm:launch-encoding}, each $s^3\widetilde m_i$ and each coordinate of $s\widetilde x_i(0)$, $s\dot{\widetilde x}_i(0)$ equals $pu^e/(H^6v^e)$ with $e\in\{1,3\}$ and $|p|\le H^7$. The time $t_\ast$ has numerator $<H^6$ and denominator $H^4$. Thus, for each reduced entry $a/b'$,
		\begin{equation}\label{eq:scaled-entry-bounds}
			\big(\max(1,|a|),b'\big)\in[1,H^7u^3]\times[1,H^6v^3].
		\end{equation}
		In the encoding of the \hyperref[sec:prelim]{Preliminaries}, an integer $z$ uses $4+2\lfloor\log_2\max(1,|z|)\rfloor$ bits. The tuple has $3(1+2+2)+1=16$ rational entries. By~\eqref{eq:scaled-entry-bounds} and Lemma~\ref{lm:launch-encoding},
		\begin{equation}\label{eq:scaled-encoding-length}
			\begin{aligned}
				|T_{\rm return}(I_{\rm grid},\alpha,\beta,\gamma)|
				&\le16\bigl(8+6\log_2(uv)+26\log_2 H\bigr)\\
				&=O(n^4\log_2^2(2n)).
			\end{aligned}
		\end{equation}
		By Lemma~\ref{cl:return-clear} and Claim~\ref{cl:newton-rescaling} with $(a,b)=(s,1)$, this instance is promised and $x_i(t)=s\widetilde x_i(t)$ for $0\le t\le t_\ast$.
		By~\eqref{eq:return-cuts}, $t_0/(BH)=2\pi+o(1)$. Lemma~\ref{lm:rounded-launch} gives
		\[
		\widetilde m_2/\mu=1+O(H^{-6}/\mu)=1+o(1).
		\]
		Since $x_1-x_2=s(X_1-X_2)$, \eqref{eq:output-length} and Lemma~\ref{cl:return-distance} give
		\begin{equation}\label{eq:distance-scale-final}
			2^{9n}|u_{4m+1}|\|x_1(t_\ast)-x_2(t_\ast)\|_2
			=\frac{t_0\mu}{BH\widetilde m_2}\left(\frac{27}{2\pi}+o(1)\right)=27+o(1).
		\end{equation}
		By~\eqref{eq:distance-scale-final} and Lemma~\ref{cl:return-terminal}, choose $n_0$ so that, for all $n\ge n_0$,
		\[
		\max\!\left\{
		\left|2^{9n}|u_{4m+1}|\,\|x_1(t_\ast)-x_2(t_\ast)\|_2-27\right|,
		\left|2^{n(7+5V(\Phi))}|u_{4m+1}|-(1+1/\theta)^{2(1-V(\Phi))}\right|
		\right\}\le1/32 .
		\]
		Since $|u_{4m+1}|>0$,
		\[
		\frac{2^{9n}|u_{4m+1}|\,\|x_1(t_\ast)-x_2(t_\ast)\|_2}{2^{n(7+5V(\Phi))}|u_{4m+1}|}
		=2^{(2-5V(\Phi))n}\|x_1(t_\ast)-x_2(t_\ast)\|_2 .
		\]
		For $V(\Phi)=0$, use $1+1/\theta>21/11$ to obtain
		\begin{subequations}\label{eq:final-gap-margins}
			\begin{equation}
				V(\Phi)=0\ \implies\ 2^{2n}\|x_1(t_\ast)-x_2(t_\ast)\|_2
				\le\frac{27+1/32}{(21/11)^2-1/32}=\frac{104665}{13991}<8.
			\end{equation}
			For $V(\Phi)=1$, $2^{12n}|u_{4m+1}|\le1+1/32$, so
			\begin{equation}
				V(\Phi)=1\ \implies\ 2^{-3n}\|x_1(t_\ast)-x_2(t_\ast)\|_2
				\ge\frac{27-1/32}{1+1/32}=\frac{863}{33}>26.
			\end{equation}
		\end{subequations}
		These inequalities prove Lemma~\ref{est:return}.
	\end{proof}
	
	\section[Hardness with Fixed Prediction Time]{Hardness with Fixed Prediction Time}\label{app:physical}
	In this appendix, we show that the computational hardness result holds even if the prediction time is a constant, and even if speeds are bounded by a constant, and also when numbers are written by usual number representation in physics. We prove Lemmas~\ref{lm:dyadic-scientific} and~\ref{lm:physical-instances}, followed by Corollary~\ref{cor:physical-scales}.
	
	Use $1\,\mathrm{AU}=149597870700\,\mathrm m$ and $1\,\mathrm{yr}=31557600\,\mathrm s$ (a Julian year). Choose the mass unit so that the gravitational constant is one.
	The rational encoding is that of the \hyperref[sec:prelim]{Preliminaries}. For $b'\in\{2,10\}$, the scientific encoding in base $b'$ (binary for $b'=2$, decimal for $b'=10$) encodes $Mb'^e$ by the integers $(M,e)$ with $b'\nmid M$ for $M\ne0$, and zero by $(0,0)$. Encode binary integers as in the \hyperref[sec:prelim]{Preliminaries}. For a decimal integer $z$, append its digits in four bits each to its sign and integer-encoded digit count. Zero has sign zero and the single digit zero.
	\begin{lemma}\label{lm:dyadic-scientific}
		For $p\in\mathbb Z$, $j\in\mathbb Z_{\ge0}$ and $b'\in\{2,10\}$, the scientific encoding of $p/2^j$ in base $b'$ has $O(1+j+\log_2(1+|p|))$ bits and is computable in time polynomial in this bound.
	\end{lemma}
	\begin{proof}
		\begin{enumerate}
			\item If $p=0$, return $(0,0)$.
			\item Set $N\leftarrow p(b'/2)^j$ and $v\leftarrow\max\{k\ge0:k\in\mathbb Z,\ (b')^k\mid N\}$.
			\item Return $(N/(b')^v,v-j)$.
		\end{enumerate}
		For $p\ne0$, steps 2 and 3 give
		\begin{equation}\label{eq:physical-dyadic-mantissa}
			\frac{N}{(b')^v}\,(b')^{v-j}=\frac{p}{2^j},\quad b'\nmid\frac{N}{(b')^v}.
		\end{equation}
		Since $(b')^v\le|N|\le5^j|p|\le 2^{3j}|p|$, the exponent satisfies
		\begin{equation}\label{eq:physical-exponent-cost}
			|v-j|\le j+\log_2|N|\le4j+\log_2|p|.
		\end{equation}
		A nonzero integer $z$ has $1+\lfloor\log_{b'}|z|\rfloor$ digits. Equations~\eqref{eq:physical-dyadic-mantissa} and~\eqref{eq:physical-exponent-cost} give the length bound. Computing $N$ needs at most $j$ multiplications by $b'/2$, and at most $1+\lfloor\log_2|N|\rfloor$ divisions by $b'$ determine $v$.
	\end{proof}
	\begin{lemma}\label{lm:physical-instances}
		For each closed formula $\Phi$, in polynomial time one can construct a promised instance $I=\bigl((m_i,x_i^0,v_i^0)_{i=1}^{3},10^9\bigr)$ with dyadic rational entries and a threshold $r=2^j$ with $j\in\mathbb Z$ and $|j|=O(n(\Phi)^4\log_2^2(2n(\Phi)))$. Let $x_i$ denote the trajectories of $I$, $D=\|x_1(10^9)-x_2(10^9)\|_2$, and $n=n(\Phi)$. In AU and Julian years,
		\begin{subequations}\label{eq:physical-bounds-stated}
			\begin{equation}
				\sup_{0\le t\le10^9}\max_{1\le i<j\le3}\|x_i(t)-x_j(t)\|_2<1.
			\end{equation}
			\begin{equation}
				\sup_{0\le t\le10^9}\max_{1\le i\le3}\|\dot x_i(t)\|_2\le5/64 .
			\end{equation}
		\end{subequations}
		Moreover $m_3/m_1\ge2^{|\Phi|}$, the bit length of the instance in each of the rational, binary scientific and decimal scientific encodings is $O(n^4\log_2^2(2n))$, and
		\begin{subequations}\label{eq:physical-gap-stated}
			\begin{equation}
				V(\Phi)=0\implies D/r<16\cdot2^{-2n}.
			\end{equation}
			\begin{equation}
				V(\Phi)=1\implies D/r\ge26\cdot2^{3n}.
			\end{equation}
		\end{subequations}
	\end{lemma}
	\begin{proof}
		For a closed $\Phi$, define $n=n(\Phi)$, let $\widetilde x_i$ solve~\eqref{eq:motion} with the masses $\widetilde m_i$ and initial data of Appendix~\ref{app:launch}, let $X_i=\widetilde x_i-\widetilde x_3$, and let $t_\ast$ be as in Lemma~\ref{cl:orb-time}. By Lemma~\ref{cl:return-clear} and~\eqref{eq:prefix-state}, \eqref{eq:reference-radius-speed} gives $\|X_i(t)\|\le2+PH^{-2}\le3$ and $\|\dot X_i(t)\|\le3/h+PH^{-2}\le4/h$ for $0\le t\le t_\ast$ and $i=1,2$.
		Pairing the $(i,j)$ and $(j,i)$ terms of~\eqref{eq:motion} for $\widetilde m_i,\widetilde x_i$ gives
		\begin{equation}\label{eq:physical-momentum}
			\sum_{i=1}^3\widetilde m_i\ddot{\widetilde x}_i
			=\sum_{1\le i<j\le3}\widetilde m_i\widetilde m_j
			\frac{(\widetilde x_j-\widetilde x_i)+(\widetilde x_i-\widetilde x_j)}
			{\|\widetilde x_j-\widetilde x_i\|_2^3}=0 .
		\end{equation}
		Integrating~\eqref{eq:physical-momentum} from $0$ to $t\in[0,t_\ast]$ and using $X_i=\widetilde x_i-\widetilde x_3$, $\widetilde m_3=1$, $\dot{\widetilde x}_3(0)=0$ and $M=\widetilde m_1+\widetilde m_2<1/8$ gives
		\begin{equation}\label{eq:physical-third-speed}
			\|\dot{\widetilde x}_3(t)\|
			=\frac{\|\sum_{i=1}^2\widetilde m_i(\dot X_i(0)-\dot X_i(t))\|}{1+M}
			\le8M/h\le1/h .
		\end{equation}
		By~\eqref{eq:physical-third-speed}, $\|\dot{\widetilde x}_i\|\le4/h+1/h=5/h$. The triangle inequality gives $\|\widetilde x_i-\widetilde x_j\|\le 3+3=6$. Set $a=10^9/(16H^3)$. Lemmas~\ref{cl:orb-prefix} and~\ref{cl:return-clear} give $t_\ast\le PBH<H^2$. Since $h^{-1}\le H^{2/s_b}$ and $s_b\ge4$,
		\begin{equation}\label{eq:physical-time-height}
			Hh\ge H^{1-2/s_b}\ge\sqrt H\ge4.
		\end{equation}
		Apply Claim~\ref{cl:newton-rescaling} with $(a,b)=(10^9/(16H^3),\,t_\ast/10^9)$. For $0\le t\le10^9$,
		\begin{equation}\label{eq:phys-rescale}
			(m_i^{\rm phys},x_i^{\rm phys}(t),\dot x_i^{\rm phys}(t))
			=\left(a^3(t_\ast/10^9)^2\widetilde m_i,\ a\widetilde x_i(t_\ast t/10^9),\ (at_\ast/10^9)\dot{\widetilde x}_i(t_\ast t/10^9)\right).
		\end{equation}
		By~\eqref{eq:phys-rescale}, Lemma~\ref{cl:return-clear}, $\|\widetilde x_i-\widetilde x_j\|\le6$, $\|\dot{\widetilde x}_i\|\le5/h$, $t_\ast<H^2$ and~\eqref{eq:physical-time-height}, for $0\le t\le10^9$ and $i\ne j$,
		\begin{equation}\label{eq:physical-separation}
			0<\,\|x_i^{\rm phys}(t)-x_j^{\rm phys}(t)\|\le6a=6\cdot10^9/(16H^3)<1.
		\end{equation}
		Moreover,
		\begin{equation}\label{eq:physical-speed}
			\|\dot x_i^{\rm phys}(t)\|\le \frac{5at_\ast}{10^9 h}<\frac{5}{16Hh}\le\frac{5}{64}.
		\end{equation}
		By~\eqref{eq:phys-rescale}, $m_3^{\rm phys}/m_1^{\rm phys}=H^6\ge2^{|\Phi|}$ since $\log_2 H>21n$.
		By Lemma~\ref{lm:launch-encoding}, each $\widetilde m_i$ and each coordinate of $\widetilde x_i(0),\dot{\widetilde x}_i(0)$ has the form $p/H^6$ with $p\in\mathbb Z$, $|p|\le H^7$.\newline Also \mbox{$H^4t_\ast\in\{1,\ldots,H^6-1\}$}. By~\eqref{eq:phys-rescale}, each coordinate of $x_i^{\rm phys}(0)$, each coordinate of $\dot x_i^{\rm phys}(0)$ and each $m_i^{\rm phys}$, respectively, have the forms
		\begin{equation}\label{eq:physical-entry-denominators}
			\frac{10^9p}{16H^9},\quad \frac{(H^4t_\ast)p}{16H^{13}},\quad \frac{10^9(H^4t_\ast)^2p}{16^3H^{23}} .
		\end{equation}
		Each denominator is a power of two. The numerator magnitudes in~\eqref{eq:physical-entry-denominators} are $\le10^9H^{19}$, so each entry has $O(\log H)$ bits: in the scientific encodings by Lemma~\ref{lm:dyadic-scientific}, and in the rational encoding since the denominators are at most $16^3H^{23}$.
		Choose positive integers $u,v$ with $u/v=a/s$. Compute
		\[
		\ell=\lfloor\log_2u\rfloor-\lfloor\log_2v\rfloor.
		\]
		Then set $j\leftarrow\ell-[u<2^\ell v]$ and $r\leftarrow2^j$. Since $2^{\ell-1}<u/v<2^{\ell+1}$, $rv\le u<2rv$. Thus,
		\begin{equation}\label{eq:physical-threshold}
			\frac{\|x_1^{\rm phys}(10^9)-x_2^{\rm phys}(10^9)\|}
			{r\,\|x_1(t_\ast)-x_2(t_\ast)\|}=\frac{u}{vr}\in[1,2) .
		\end{equation}
		Here $x_i$ is the trajectory of Lemma~\ref{est:return}; the trajectories, masses and $D$ of the statement are $x_i^{\rm phys}$, $m_i^{\rm phys}$ and $\|x_1^{\rm phys}(10^9)-x_2^{\rm phys}(10^9)\|$. The two bounds of its quantitative form and~\eqref{eq:physical-threshold} give $D/r<2\cdot8\cdot2^{-2n}$ for $V(\Phi)=0$ and $D/r\ge1\cdot26\cdot2^{3n}$ for $V(\Phi)=1$. With $1\le B<2\alpha\le2H$, $1<\gamma<H$, $H^{-6}\le\widetilde m_2\le1$ and $H^{-1}\le\xi\le1$,~\eqref{eq:output-length} gives
		\begin{equation}\label{eq:physical-threshold-bits}
			H^{-7}<\frac{a}{s}
			=\frac{10^9B\widetilde m_2\gamma\,2^{9n}}{16H\xi}
			<10^{10}2^{9n}H^2 .
		\end{equation}
		By~\eqref{eq:physical-threshold-bits}, $-7\log_2H-1<j=\lfloor\log_2(a/s)\rfloor<\log_2(10^{10})+9n+2\log_2 H$.
		By Lemmas~\ref{lm:launch-encoding} and~\ref{lm:dyadic-scientific}, both $|j|$ and the bit length of the instance $\bigl((m_i^{\rm phys},x_i^{\rm phys}(0),\dot x_i^{\rm phys}(0))_{i=1}^3,10^9\bigr)$ are $O(n^4\log_2^2(2n))$ in each encoding. Equations~\eqref{eq:physical-separation} and~\eqref{eq:physical-speed} prove~\eqref{eq:physical-bounds-stated}. Lemmas~\ref{lm:rounded-launch}, \ref{cl:orb-time} and~\ref{lm:dyadic-scientific} compute this instance and $r$ in polynomial time.
	\end{proof}
	\begin{corollary}\label{cor:physical-scales}
		The problem in Theorem~\ref{th:main} is $\mathrm{PSPACE}$-hard when restricted to promised instances with $t_\ast=10^9$ satisfying~\eqref{eq:physical-bounds-stated}; in AU and Julian years, every pair separation is below $1$~AU and every speed below $0.67$~km/s on $[0,t_\ast]$. This holds in the rational, binary and decimal scientific encodings, with $|I|$ measured in the chosen encoding. The instance of Lemma~\ref{lm:physical-instances} for a closed formula $\Phi$ has $m_3/m_1\ge2^{|\Phi|}$.
	\end{corollary}
	\begin{proof}
		Fix $0<\delta<1/4$ and a closed formula $\Phi$. For the instance $I$, the distance $D$ and the threshold $r$ of Lemma~\ref{lm:physical-instances}, each of the three encodings satisfies
		\begin{equation}\label{eq:physical-length-limit}
			\frac{|I|^\delta}{n}=O\!\left(\frac{\log_2^{2\delta}(2n)}{n^{1-4\delta}}\right)\longrightarrow0 .
		\end{equation}
		By~\eqref{eq:physical-length-limit}, choose $n_0$ so that $|I|^\delta\le n$ for all $n\ge n_0$. For every $2^{|I|^\delta}$-approximation $y$ to $D$,~\eqref{eq:approx} gives
		\begin{equation}\label{eq:physical-padded-length}
			2^{-n}D/r\le 2^{-|I|^\delta}D/r\le y/r\le 2^{|I|^\delta}D/r\le2^nD/r .
		\end{equation}
		Substitute the two bounds from~\eqref{eq:physical-gap-stated} in~\eqref{eq:physical-padded-length}:
		\begin{subequations}\label{eq:physical-bit}
			\begin{equation}
				V(\Phi)=0\implies y/r< 2^n\cdot16\cdot2^{-2n}<1.
			\end{equation}
			\begin{equation}
				V(\Phi)=1\implies y/r\ge2^{-n}\cdot26\cdot2^{3n}>1.
			\end{equation}
		\end{subequations}
		With $\delta=1/5$,~\eqref{eq:physical-bit} gives $[y>r]=V(\Phi)$. Lemmas~\ref{lm:physical-instances} and~\ref{lm:tqbf-complete} give the polynomial-time reduction. In kilometres per second,~\eqref{eq:physical-bounds-stated} gives
		\begin{equation}\label{eq:physical-speed-conversion}
			\frac5{64}\frac{149597870700}{31557600\cdot1000}<0.67 .\qedhere
		\end{equation}
		
	\end{proof}
	
	\phantomsection\section*{Average-case Complexity of the Three-Body Problem}\label{sec:average-prediction}
	\label{supp:average-source}
	\addcontentsline{toc}{section}{Average-case prediction}
	
	In this section, we show that the hardness result also holds on average rather than worst case complexity: there is a distribution of hard instances, that one can sample from efficiently. Specifically,  
	this section proves Corollary~\ref{cor:average}. 
	We give further preliminaries on randomized algorithms before stating and proving this result. 
	
	\topic{Randomized algorithms}
	All probabilities are over the algorithm's independent fair random bits. A randomized algorithm is polynomial-time if it runs in time polynomial in the input length for every choice of random bits. A language $L$ is in $\mathrm{BPP}$ if some randomized polynomial-time algorithm $B$ satisfies $\Pr[B(x)=[x\in L]]\ge 2/3$ for every binary string $x$.
	
	An \emph{instance checker} for $L$ is a randomized polynomial-time algorithm $Q$ with the following guarantee~\cite[Def.~5.3]{trevisan-vadhan}. On input $x$, $Q$ may query a Boolean function $C$. Each query $u$ returns $C(u)$. Write $Q^C(x)$ for the resulting output, which is a bit or the failure symbol $\bot$. Write $Q^L(x)$ when each query $u$ returns $[u\in L]$. For every $x\in\{0,1\}^*$ and every $C:\{0,1\}^*\to\{0,1\}$,
	\[
	\Pr[Q^L(x)=[x\in L]]=1,
	\qquad
	\Pr[Q^C(x)=1-[x\in L]]\le 1/4.
	\]
	\begin{lemma}\label{lm:average-source}\textup{(Consequence of~\cite[Lem.~28]{sudan-trevisan-vadhan} and~\cite[Thms.~5.2, 5.4]{trevisan-vadhan}.)}
		There exist a language $H\in\mathrm{PSPACE}$ and a randomized polynomial-time algorithm with output $Z_n\in\{0,1\}^*$ on input $1^n$, for each integer $n\ge1$, such that the following holds.
		If a randomized polynomial-time algorithm $B$ with outputs in $\{0,1\}$ satisfies
		\begin{equation}\label{eq:avg-hypothesis}
			\exists n_0\in\mathbb Z_{>0}\ \ \forall n\in\mathbb Z_{\ge n_0},\quad
			\Pr[B(Z_n)=[Z_n\in H]]\ge2/3,
		\end{equation}
		then $\mathrm{BPP}=\mathrm{PSPACE}$. In~\eqref{eq:avg-hypothesis}, the random bits of $B$ are independent of those that produce $Z_n$.
	\end{lemma}
	
	\begin{proof}[Proof of Lemma~\ref{lm:average-source}]
		\setcounter{proofclaim}{0}
		\renewcommand{\theproofclaim}{\getrefnumber{lm:average-source}(\alph{proofclaim})}
		\renewcommand{\theHproofclaim}{average-source.\arabic{proofclaim}}
		By~\cite[Thm.~5.4]{trevisan-vadhan}, choose a $\mathrm{PSPACE}$-complete language $L$, an instance checker $Q$ for $L$, and a polynomial $\ell$ such that every query on $x$ has length $\ell(|x|)$.
		For each integer $n\ge1$, list \mbox{$([x\in L])_{x\in\{0,1\}^n}$} in lexicographic order. Encode this string of $2^n$ bits by the binary code of~\cite[Lemma~28]{sudan-trevisan-vadhan} whose message length is $2^n$ and whose decoder~\cite[Def.~22]{sudan-trevisan-vadhan} applies to every word that agrees with the codeword in at least a fraction $1/2+1/16$ of the positions.
		Let $N_n$ be the codeword length and $w_n(j)$ its $j$th bit, $0\le j<N_n$.
		For $0\le j<N_n$, let $b$ be the binary representation of $j$ without leading zeros (use $0$ for zero). By~\cite[proofs of Lemmas~25 and~28]{sudan-trevisan-vadhan}, $N_n$ is computable from $1^n$ in $n^{O(1)}$ time and $\log_2 N_n=O(n)$. Encode the pair by
		\begin{equation}\label{eq:code-query-encoding}
			(1^n,j)=1^n00\,1^{|b|}0b,\quad |(1^n,j)|=n+3+2|b|=O(n).
		\end{equation}
		Let $M$ decide $L$ in space $s_M(n)=n^{O(1)}$. The encoder computes $w_n(j)$ in working space $O(\log_2 2^n)$ with queries to $[x\in L]$, $|x|=n$~\cite[proof of Theorem~5.2]{trevisan-vadhan}. Answer each query by running $M$, reusing its work tapes. The total space is
		\begin{equation}\label{eq:code-query-space}
			O(\log_2 2^n)+s_M(n)=n^{O(1)}.
		\end{equation}
		Given $z$, check in $|z|^{O(1)}$ time whether $z=(1^n,j)$ as in~\eqref{eq:code-query-encoding} with $n\ge1$ and $j<N_n$, and reject if not. Otherwise $n\le|z|$, so~\eqref{eq:code-query-space} gives
		\begin{equation}\label{eq:avg-language}
			H=\{(1^n,j):n\ge1,\ j\in\mathbb Z,\ 0\le j<N_n,\ w_n(j)=1\}\in\mathrm{PSPACE}.
		\end{equation}
		On input $1^n$, the algorithm with output $Z_n$ draws $k=\lceil\log_2 N_n\rceil+5$ independent fair bits, read as an integer $0\le U<2^k$, and outputs $Z_n=(1^n,J)$ with
		\begin{equation}\label{eq:code-sample-law}
			J=U-N_n\lfloor U/N_n\rfloor\in\{0,\ldots,N_n-1\}.
		\end{equation}
		Here $2^k\ge32N_n$. Integer division on $k=O(n)$ bits takes polynomial time.
		
		Fix a randomized polynomial-time algorithm $B$ with outputs in $\{0,1\}$ satisfying~\eqref{eq:avg-hypothesis} and an integer $n\ge1$ with $\Pr[B(Z_n)=[Z_n\in H]]\ge2/3$.
		Fix an integer $c\ge1$ such that $(n+2)^c$ bounds the running time of $B(1^n,j)$ for all $n\ge1$ and $0\le j<N_n$.
		Draw $\rho$ uniformly from $\{0,1\}^{(n+2)^c}$ independently of $U$. Write $B(z;\rho)$ for the output of $B$ on $z$ with random bits $\rho$, and define
		\begin{equation}\label{eq:avg-agreement}
			a(\rho)=\frac{1}{N_n}\sum_{j=0}^{N_n-1}[B(1^n,j;\rho)=w_n(j)].
		\end{equation}
		\begin{proofclaim}\label{cl:avg-tape}
			$\Pr_\rho[a(\rho)\ge9/16]\ge1/6$.
		\end{proofclaim}
		\begin{claimproof}
			For $0\le j<N_n$, \eqref{eq:code-sample-law} gives
			\begin{equation}\label{eq:supp-residue-mass}
				\Pr[J=j]=2^{-k}\!\left(1+\left\lfloor\frac{2^k-1-j}{N_n}\right\rfloor\right)\le N_n^{-1}+2^{-k}.
			\end{equation}
			By~\eqref{eq:avg-hypothesis}, \eqref{eq:avg-language}, \eqref{eq:avg-agreement} and~\eqref{eq:supp-residue-mass},
			\begin{align}
				2/3&\le\sum_{j=0}^{N_n-1}\Pr[J=j]\,\Pr_\rho[B(1^n,j;\rho)=w_n(j)]\notag\\
				&\le(1+N_n2^{-k})\,\mathbb E_\rho a(\rho)\le(33/32)\mathbb E_\rho a(\rho) .\label{eq:supp-mean-agreement}
			\end{align}
			For $p=\Pr_\rho[a(\rho)\ge9/16]$, splitting according to whether $a(\rho)\ge9/16$ gives $\mathbb E_\rho a(\rho)\le(9/16)(1-p)+p$. By~\eqref{eq:supp-mean-agreement},
			\begin{equation}\label{eq:supp-good-tape}
				p\ge\frac{\mathbb E_\rho a(\rho)-9/16}{1-9/16}
				\ge\frac{(32/33)(2/3)-9/16}{7/16}=\frac{19}{99}>\frac16 .\qedhere
			\end{equation}
		\end{claimproof}
		
		Initialize $\mathcal C_n\leftarrow()$. Repeat the following trial independently $16$ times.
		\begin{enumerate}
			\item Draw $\rho$ and give the oracle $j\mapsto B(1^n,j;\rho)$ to the decoder of~\cite[Lem.~28]{sudan-trevisan-vadhan}. It returns a list of randomized programs $D$ with access to that oracle.
			\item For each $D$, draw $s=8(n+2)+1$ independent tapes $r_1,\ldots,r_s$. Append the following program $C$ to $\mathcal C_n$.
		\end{enumerate}
		With $r_1,\ldots,r_s$ fixed, define
		\begin{equation}\label{eq:decoded-majority-program}
			C(x)=\left[2\sum_{i=1}^s D(x;r_i)>s\right]\quad(x\in\{0,1\}^n).
		\end{equation}
		\begin{proofclaim}\label{cl:avg-list}
			$\Pr[\exists C\in\mathcal C_n\ \forall x\in\{0,1\}^n,\ C(x)=[x\in L]]\ge3/4$.
		\end{proofclaim}
		\begin{claimproof}
			Consider one trial and let $\mathcal D$ be the list returned in its step 1. If $a(\rho)\ge9/16$, then~\cite[Defs.~20 and~22, Remark~21 and Lemma~28]{sudan-trevisan-vadhan}
			\begin{equation}\label{eq:list-pointwise-success}
				\Pr\!\left[\exists D\in\mathcal D:\ 
				\min_{x\in\{0,1\}^n}\Pr_r[D(x;r)=[x\in L]]\ge 3/4\right]\ge3/4 .
			\end{equation}
			Fix $D\in\mathcal D$ with $\min_{x\in\{0,1\}^n}\Pr_r[D(x;r)=[x\in L]]\ge3/4$, as in~\eqref{eq:list-pointwise-success}. For each $x$, \href{https://doi.org/10.1080/01621459.1963.10500830}{Hoeffding's inequality} in~\eqref{eq:decoded-majority-program} gives
			\begin{equation}\label{eq:code-pointwise-majority}
				\Pr[C(x)\ne[x\in L]]\le \exp\!\big(-2s(3/4-1/2)^2\big)=e^{-s/8}.
			\end{equation}
			Summing~\eqref{eq:code-pointwise-majority} over $x$ gives
			\begin{equation}\label{eq:supp-decoding-majority}
				\Pr[\exists x\in\{0,1\}^n,\ C(x)\ne[x\in L]]
				\le2^n e^{-(8(n+2)+1)/8}=(2/e)^n e^{-17/8}<1/4 .
			\end{equation}
			By Claim~\ref{cl:avg-tape}, \eqref{eq:list-pointwise-success}, \eqref{eq:supp-decoding-majority} and independence of the $16$ trials,
			\begin{equation}\label{eq:supp-list-trials}
				\Pr[\forall C\in\mathcal C_n\ \exists x\in\{0,1\}^n,\ C(x)\ne[x\in L]]
				\le\bigl(1-\tfrac16(\tfrac34)^2\bigr)^{16}
				= (29/32)^{16}\le e^{-3/2}<1/4 .\qedhere
			\end{equation}
		\end{claimproof}
		
		Let $x\in\{0,1\}^n$. Every query of $Q$ on $x$ has length $\ell(n)$. By the definition of $Q$, for each Boolean oracle $C$,
		\begin{equation}\label{eq:average-checker-soundness}
			\Pr[Q^C(x)=1-[x\in L]]\le1/4 .
		\end{equation}
		Fix $n_0$ satisfying~\eqref{eq:avg-hypothesis}. Consider the following randomized algorithm on input $x$.
		\begin{enumerate}
			\item If $\ell(n)<n_0$, use the singleton list containing the stored truth table of $L$ on $\{0,1\}^{\ell(n)}$. Otherwise generate $\mathcal C_{\ell(n)}$ as in Claim~\ref{cl:avg-list}. Denote the resulting list by $(C_i)_{i=1}^N$ and extend each $C_i$ by zero on inputs of other lengths.
			\item Set $s\leftarrow\lceil\log_4(12(1+N))\rceil$. For $1\le i\le N$ and $1\le j\le s$, draw independent tapes and compute $b_{ij}\leftarrow Q^{C_i}(x)$.
			\item Return $b_{i1}$ for the least $i$ with $b_{i1}=\cdots=b_{is}\in\{0,1\}$. If no such $i$ exists, return $0$.
		\end{enumerate}
		Let $b$ be the returned bit. If some $C_i$ agrees with $L$ on $\{0,1\}^{\ell(n)}$, then $b_{i1}=\cdots=b_{is}=[x\in L]$ with probability one, by the definition of an instance checker. By~\eqref{eq:average-checker-soundness},
		\[
		\Pr[\exists i\le N:\ b_{i1}=\cdots=b_{is}=1-[x\in L]\mid (C_i)_{i=1}^N]\le\sum_{i=1}^N(1/4)^s.
		\]
		By Claim~\ref{cl:avg-list}, the probability that no $C_i$ agrees with $L$ on $\{0,1\}^{\ell(n)}$ is at most $1/4$. Hence,
		\begin{equation}\label{eq:average-checker-error}
			\Pr[b\ne[x\in L]]\le\tfrac14+\mathbb E[N4^{-s}]
			\le\tfrac14+\tfrac1{12}=\tfrac13 .
		\end{equation}
		By~\cite[Def.~22 and Lemma~28]{sudan-trevisan-vadhan}, the list takes $(1+\ell(n))^{O(1)}$ time to generate and $N\le(1+\ell(n))^{O(1)}$. Each oracle call costs $(1+\ell(n))^{O(1)}$. By~\eqref{eq:average-checker-error}, $L\in\mathrm{BPP}$.
		Fix $x\in\{0,1\}^*$. For $A\in\mathrm{PSPACE}$, take a polynomial-time reduction $f$ from $A$ to $L$ and a randomized polynomial-time algorithm $D$ with $\Pr[D(u)=[u\in L]]\ge2/3$ for every $u$. Then
		\begin{equation}\label{eq:average-reduction-error}
			\Pr[D(f(x))\ne[x\in A]]=\Pr[D(f(x))\ne[f(x)\in L]]\le1/3.
		\end{equation}
		For $A\in\mathrm{BPP}$ let $D$ decide $A$ in time $p(n)$, with $p$ an integer-valued polynomial and $n=|x|$. Enumerating all $r\in\{0,1\}^{p(n)}$ and counting those with $D(x;r)=1$ uses $O(p(n)+1)$ bits of work space for $r$, the simulated configuration of $D$ and the count. This decides $A$ in polynomial space, since
		\begin{equation}\label{eq:bpp-space-count}
			[x\in A]=\left[2\!\sum_{r\in\{0,1\}^{p(n)}} D(x;r)>2^{p(n)}\right].
		\end{equation}
		Equations~\eqref{eq:average-reduction-error} and~\eqref{eq:bpp-space-count} give $\mathrm{PSPACE}=\mathrm{BPP}$.
	\end{proof}
	A \emph{sampler} is a randomized algorithm $S$ that, on input $1^n$ for each integer $n\ge1$, outputs a promised three-body instance $S(1^n)$ in time polynomial in $n$. A \emph{predictor} is a randomized algorithm $A$ that, on input a promised three-body instance $I$, outputs a rational number $A(I)$ in time polynomial in $|I|$. Both time bounds hold for every choice of random bits. For each $n$, let $I=S(1^n)$ and $Y=A(I)$, where the random bits of $A$ are independent of those of $S$, and let $d(I)=\lVert x_1(t_\ast)-x_2(t_\ast)\rVert_2$ for the trajectories $x_1,x_2$ and the observation time $t_\ast$ of $I$.
	\begin{predictioncorollary}\label{cor:average}
		\itshape If $\mathrm{BPP}\ne\mathrm{PSPACE}$, there is a sampler $S$ such that, for every predictor $A$,
		$\Pr\!\left[2^{-|I|^{1/5}}d(I)\le Y\le 2^{|I|^{1/5}}d(I)\right]<2/3$ for infinitely many $n$.
	\end{predictioncorollary}
	
	\begin{proof}[Proof of Corollary~\ref{cor:average}]
		Fix $H$ and $Z_n$ from Lemma~\ref{lm:average-source}. Apply Theorem~\ref{th:main} to $H$. Its polynomial-time reduction gives $(I(z),r(z))$ for each $z\in\{0,1\}^*$. Every $2^{|I(z)|^{1/5}}$-approximation $y$ to $d(I(z))$ satisfies
		\begin{equation}\label{eq:avg-bit}
			[y>r(z)]=[z\in H].
		\end{equation}
		Let the sampler $S$ on $1^n$ output $I=I(Z_n)$, and let $Y=A(I)$. For $B(z)=[A(I(z))>r(z)]$,~\eqref{eq:avg-bit} gives, for every choice of the random bits of $S$ and $A$,
		\[
		[2^{-|I|^{1/5}}d(I)\le Y\le 2^{|I|^{1/5}}d(I)]\le[B(Z_n)=[Z_n\in H]].
		\]
		Taking expectations gives
		\begin{equation}\label{eq:supp-average-transfer}
			\Pr[B(Z_n)=[Z_n\in H]]
			\ge\Pr\!\left[2^{-|I|^{1/5}}d(I)\le A(I)\le2^{|I|^{1/5}}d(I)\right].
		\end{equation}
		The sampler and $B$ run in polynomial time by composition. If the right side of~\eqref{eq:supp-average-transfer} is $\ge2/3$ for all sufficiently large $n$, then $B$ satisfies~\eqref{eq:avg-hypothesis}. Lemma~\ref{lm:average-source} now gives $\mathrm{BPP}=\mathrm{PSPACE}$.
	\end{proof}
	
	\newpage
	


\end{document}